\providecommand{\OutputMode}{0}
\documentclass[aps,prl,reprint,amsmath,amssymb,nofootinbib]{revtex4-2}
\usepackage{graphicx,xcolor}
\usepackage[colorlinks=true,allcolors=blue!52!black]{hyperref}

\newcommand{\lead}[1]{\par\textit{#1.}---}
\newcommand{\PaperTitle}{Hamiltonian Formulation of Chiral Lattice Gauge Theories}
\newcommand{\FirstAuthor}{Nathaniel Craig}
\newcommand{\FirstAffiliation}{Kavli Institute for Theoretical Physics,
  University of California,
  Santa Barbara, CA 93106, USA}
\newcommand{\SecondAffiliation}{Department of Physics,
  University of California,
  Santa Barbara, CA 93106, USA}
\newcommand{\ThirdAffiliation}{OpenAI,
  San Francisco, CA 94158, USA}
\newcommand{\Byline}{\FirstAuthor}
\hypersetup{pdftitle={\PaperTitle},hypertexnames=false,bookmarksnumbered=true,bookmarksopen=true,bookmarksopenlevel=1,bookmarksdepth=2}
\newcommand{\SMOnlyRefs}{%
  QuinnWeinstein,DiskFlow,SlabFlow,Bock,StagCharge,StagH,StagABJ,%
  StagFull,StagNonsinglet,WilsonCharge,AxialHilbert,OnsagerKT,AnomCPT,StagEdge,%
  FX,MatsuiCanonical,ImprovedGW,HOverlap,HayataChiral,OS,LusTM,%
  OSLat,KU,Hsu,Wit26,Liu,MisumiAPS,GrossWilczek,%
  Politzer,NC2,Swift,NeubCTRX,Waveguide,WaveguideStrong,StagCancel,%
  Zakharov,VillainFerm,ChiPump,VillainGauge,LootensS,KDAnom,KDLattice,%
  Ayyar,CS,Stagger,ButtHiggs,SMGGuide,ButtSMG,RazamatTong,%
  TongSMG,BaezHuerta,HernandezSundrum,HernandezBoucaud,Wilson77,Hastings07,Hastings17,%
  TarantinoFidkowski,WangGu,HallProjector,Simon,Yarotsky,BHM,BH,%
  NSYF,HW,Osborne,BMNS,HJL,BDN,NSY,%
  Prekopa,KollerBaal,DRS,MooreFleming,BosonNN,ExactMap,DiracRotor,%
  Copetti,BosonicAxial,BosonicChiral,KS81,WittenBerry,Gurarie,YouWOX,%
  XuXu,Rebbi,CCP,Pelissetto,Kubo,PoppitzShangSplit,Kik345,%
  Mastropietro,BD,GeorgiKaplanMorin,GG72,GEM,WY,DGL,%
  Adler,BellJackiw,AS3,APS3,Christ80,AGP,Mace,%
  NN83,BIM,AnberPoppitz,KuwaharaSaito,KlinkhamerLee,Klich,GG74}
\newcommand{\suppcitation}{%
  \ifnum\OutputMode=0\relax
    See the \hyperlink{supp.start}{Supplemental Material} following the Letter%
  \else
    See Supplemental Material at [URL to be inserted by the publisher]%
  \fi\space for the two Hamiltonians, proofs, spectroscopy and real-time calculations, including Refs.%
  ~\expandafter\cite\expandafter{\SMOnlyRefs}}
\newcommand{\SMref}[2]{%
  \ifnum\OutputMode=0\relax\hyperref[sec:#1]{S#2}\else S#2\fi}
\begin{document}
\ifnum\OutputMode<2\relax

\title{\PaperTitle}
\author{\FirstAuthor}
\affiliation{\FirstAffiliation}
\affiliation{\SecondAffiliation}
\affiliation{\ThirdAffiliation}
\begin{abstract}
We present a Hamiltonian lattice formulation of chiral gauge theories in $3+1$ dimensions whose mirror fermions are gapped by a pairing field that preserves the gauge symmetry. Our approach is illustrated with two realizations of a gauge-invariant Hamiltonian coupling three generations of $\mathbf{10}\oplus\overline{\mathbf5}$ fermions to dynamical $\mathrm{SU}(5)$ gauge fields; the same matter interaction admits the Standard Model gauge group. The first realization provides a rigorous proof of principle, while the second suggests realistic prospects for simulation.
\end{abstract}
\maketitle

It is a truth universally acknowledged that a chiral gauge theory in four spacetime dimensions must be in want of a nonperturbative regulator. Such a regulator is obligatory for a nonperturbative definition of the Standard Model. The lattice is a natural candidate, whether a spatial lattice for a Hamiltonian formulation or a Euclidean spacetime lattice for a path integral~\cite{KS,Wilson74}. While this has proved tremendously successful for QCD~\cite{PDGLattice,FLAG24}, it has remained elusive for chiral theories such as the Standard Model. Fermion doubling is the main culprit, as encoded by the Nielsen--Ninomiya theorem~\cite{NN1,NN,Friedan}. 

Overlap fermions suggest a resolution to the doubling problem on Euclidean lattices~\cite{Kap92,ShamirWall,NNOverlap,overlap}. The overlap Dirac operator satisfies the Ginsparg--Wilson relation~\cite{GW,Neub0,Neub}, permitting an exact chiral symmetry at finite lattice spacing~\cite{LusSym}. This shifts the burden to gauge invariance~\cite{NeubGeom,LusNA}, where generalizations of L\"{u}scher's construction for Abelian chiral gauge theories have recently yielded a local, gauge-invariant integration measure for the Standard Model and other nonabelian gauge theories~\cite{overlap,LusA,LusP,KK,Craig,Yuan}. However, at finite lattice spacing, reflection positivity violation in both free~\cite{Lu} and interacting~\cite{NC} theories of overlap Weyl fermions obstructs the usual reconstruction of a unitary real-time theory from Euclidean correlators.\footnote{Overlap fermions have nevertheless provided a successful starting point for the existence proof of chiral $\mathrm{SU}(5)$ gauge theory in the continuum~\cite{OAISU5}.} Despite considerable recent progress~\cite{GK,GKOverlap,Kap24,KapSen24,GioiaT,Misumi,TPF,SenDisk,Grabowska,Su,StagWall}, the challenge remains to formulate a chiral nonabelian gauge theory using a finite-range Hamiltonian directly in three spatial dimensions.

One longstanding hope for a Hamiltonian construction is to gap the unwanted mirror fermions while preserving the gauge symmetry~\cite{EP,CH,Montvay,CTRX,AokiMajorana,BMP,Wen,YouXu,BenTovZee,DeMarcoWen,WangWen1D,WW,Zeng,Araki}. Yet challenges abound: the global symmetry one hopes to gauge can break~\cite{GPR,PSReview}, the light fermions can lose their gauge interactions~\cite{GPS}, or light charged states can appear in current correlators even when the elementary mirror propagators appear gapped~\cite{GiedtPoppitz,PSMatching,CGP}. In this paper we give a Hamiltonian lattice formulation of chiral $\mathrm{SU}(5)$ gauge theory in $3+1$ dimensions that overcomes these challenges. The microscopic fermion content is vectorlike, but interactions with a pairing field gap only the unwanted partners while preserving the gauge symmetry. Our starting point is Wen's proposal for a two-layer system~\cite{Wen}. In the Kitaev--Wen mechanism for symmetric mass generation~\cite{Wen,BenTovZee,FK,YBX,YouXu,DeMarcoWen,WangYou}, a ten-component unit vector specifies how sixteen Weyl fermions pair. Although fixing its direction gaps all sixteen at the expense of the symmetry, Wen argued that the gap should survive if the direction fluctuates sufficiently to restore the symmetry while varying slowly on the lattice scale. Kikukawa found evidence for such a symmetric gap using Euclidean overlap fermions~\cite{Kik16}. More generally, Wang and Wen argued that a symmetric gapping interaction should exist from the classification of anomalies~\cite{WW}.

The challenge is to disorder the pairing field at long distances while keeping its orientation slowly varying on the scale of a fermion hop. We therefore place the independent orientations on a coarser lattice than the fermions that pair. On the finer lattice we interpolate between neighboring orientations at fixed pairing strength, allowing us to bound the effect of spatial variations on the fermion gap. We arrange for the fermions to change partners in the very transition that reorients the field, an idea anticipated in a related Abelian construction by Thorngren, Preskill, and Fidkowski~\cite{TPF}.

We present two realizations of this idea. In the first, at the price of extreme parameter choices, we prove a mirror gap at sufficiently weak nonzero gauge coupling, uniformly in volume. In the second, weak-coupling estimates on a $32^3$ lattice at bare coupling $g_0=0.01$ suggest that we can resolve a chiral gauge interaction in real time below the expected mirror threshold.

\section*{Hamiltonian}

In both constructions we use periodic $\mathrm{SU}(5)$ gauge fields and antiperiodic fermions on a cubic lattice of spacing $a$ and length $L=na$, with $n$ even. Every site carries three generations of the left-handed field $\mathrm L$ and its right-handed mirror $\mathrm R$, both two-component spinors in $\mathbf{10}\oplus\overline{\mathbf5}$.

The link matrices $U_\ell$ have ordered product $U_p$ around plaquette $p$. Electric fields $E_\ell^\alpha$ generate link rotations with $\operatorname{tr}(t^\alpha t^\beta)=\delta^{\alpha\beta}/2$ for the fundamental generators. With the Kogut--Susskind gauge energy~\cite{KS} we have, up to a constant,
\begin{equation}
 \textstyle
 aH=\dfrac{g_{0}^2}{2}\sum\limits_{\ell,\alpha}(E_\ell^\alpha)^2
 +\dfrac{10}{g_{0}^2}\sum\limits_p\bigl(1-\frac{\operatorname{Re}\operatorname{tr} U_p}{5}\bigr)
 +\sum\limits_{A=1}^3 \mathcal D_A[U],
 \label{eq:H}
\end{equation}
where $g_0$ is the bare coupling. The two constructions differ in $\mathcal D_A[U]$, the matter Hamiltonian in lattice units for generation $A$, including the dynamics of the pairing field (Secs.~\SMref{matter-e}{2E} \& \SMref{practical}{11}).

Gauss's law requires invariance under a common rotation of incident links and all generations at each site. Both Hamiltonians preserve this invariance. At finite $n$ only the nonnegative self-adjoint electric energy is unbounded. Thus $H$ is self-adjoint and bounded below on physical states. Evolution is unitary and physical Euclidean correlators obey reflection positivity (Secs.~\SMref{compact-a}{1A} \& \SMref{practical}{11})~\cite{supp}.

\lead{Pairing the mirror fermions}
Consider one generation with links set to the identity. Near zero momentum we want the Weyl Hamiltonian $-\boldsymbol\sigma\cdot k$ for $\mathrm L$, with Pauli matrices $\boldsymbol\sigma$ and physical momentum $k/a$. In both constructions a momentum-dependent mass couples $\mathrm L$ to $\mathrm R$ at the would-be doubler momenta. Near zero momentum we must give $\mathrm R$ a mass while keeping $\mathrm L$ massless. No bilinear in $\mathrm R$ alone can do so while preserving $\mathrm{SU}(5)$.

We would like the mirrors to pair on the finer lattice, where the pairing field varies little between neighbors. To move the problem there we introduce a left-handed field $\mathrm L'$ and a right-handed field $\mathrm R'$, each with an additional singlet to complete the $\mathbf{16}$ of $\mathrm{Spin}(10)$.

At low momentum the charged flavors of $\mathrm L'$ give $\mathrm R$ a Dirac mass. Near the other zeros of its kinetic term $\mathrm L'$ instead mixes with $\mathrm R'$, lifting the doublers of both primed fields. The $\mathrm L'$ singlet has no partner in $\mathrm R$, so we give it a Majorana mass. This leaves the sixteen flavors of $\mathrm R'$ to gap by the Kitaev--Wen mechanism.

We introduce a pairing field \(X\), a complex scalar of unit norm transforming in the fundamental of \(\mathrm{SU}(5)\). Its orientation determines which mirror fermions pair, while its fixed length ensures that the local pairing strength never vanishes. At each auxiliary site the interpolated field specifies the pairing Hamiltonian
\begin{equation}
 \begin{aligned}
 h_{\rm pair}(X)={}&s'F'_a X^a
 -{T'}^{ab}F'_a X_b^*\\
 &-\frac18\epsilon_{abcde}{T'}^{ab}{T'}^{cd}X^e
 +\mathrm{h.c.}
 \end{aligned}
 \label{eq:pair}
\end{equation}
where $s'$, ${T'}^{ab}=-{T'}^{ba}$ and $F'_a$ denote the $\mathbf1$, $\mathbf{10}$ and $\overline{\mathbf5}$ components of $\mathrm R'$, respectively, with $a,b=1,\ldots,5$. Repeated $\mathrm{SU}(5)$ indices are summed and spinor indices are contracted antisymmetrically.

In Eq.~\eqref{eq:pair}, $X$ plays the role of a fundamental $\mathrm{SU}(5)$ Higgs field of fixed length. Taking $X=\mathbf e_5$, the fifth coordinate vector, leaves $\mathrm{SU}(4)$ unbroken. In the usual Standard Model embedding the three terms give unit Dirac masses to the mirror neutrino, the down quarks and charged lepton, and the up quarks, respectively. All uniform directions are related by $\mathrm{SU}(5)$ and give the same spectrum (Sec.~\SMref{matter-c}{2C}).

\lead{The Dirac sea}
The pairing field \(X\) may at first seem an artificial ingredient of the lattice theory, but its physical significance becomes apparent when we consider how a finite Dirac sea can reproduce the physics of the continuum. In the continuum, we take for granted that spectral flow can bring three quarks and a lepton per generation out of the Dirac sea~\cite{thooft}. But the Dirac sea on a finite lattice has a bottom. If fermion number were conserved, lifting four fermions out of the sea would leave behind four holes, precisely cancelling the anomalous change in fermion number~\cite{Banks91,GSn}. We need a vacuum that can surrender four fermions without leaving any holes behind.

Pairing allows the vacuum to be a superposition of states with different fermion numbers. The difficulty is that no two of our four fermions form a gauge singlet. Here \(X\) supplies the gauge quantum numbers needed to make each pairing term a singlet.

To see how this works, quantize each independent \(X_j\) as a rotor on \(S^9\). In the rotationally invariant ground state all orientations are equally probable. A single pair in Eq.~\eqref{eq:pair} carries a factor of \(X\) or \(X^*\), which averages to zero. Two complementary pairs carry a factor of \(X^a X_b^*\), whose average is \(\delta^a_b/5\). Thus even the simple on-site pairing Hamiltonian has a vacuum in which the empty state and a four-fermion singlet containing a \(QQQ\ell\) component occur with the very same rotor wave function.

We can now see why the rotor, seemingly so essential on the lattice, need have no counterpart in the continuum particle spectrum. Its role is to carry color between the two pairs that together have the quantum numbers of one generation's contribution to the continuum 't~Hooft vertex. In the solvable models below, the energy required to excite a rotor grows as $1/a$ and its correlation time shrinks to zero in the continuum limit. Yet the equal-time fluctuations that allow the Dirac sea to surrender four fermions at a time survive unchanged (Sec.~\SMref{continuum}{17}).

\lead{Restoring the symmetry}
Averaging the mass matrix itself would give zero. We instead restore the symmetry by superposing paired vacua. For each configuration $\mathcal X=\{X_j\}$ of the pairing field, let $|\Omega(\mathcal X)\rangle$ denote the corresponding fermion vacuum. With links set to the identity we seek a ground state
\begin{equation}
 |\Psi_0\rangle=\int[dX]\,|\mathcal X\rangle
 \otimes|\Omega(\mathcal X)\rangle,
 \label{eq:paired-ground-state}
\end{equation}
where $[dX]$ is the product of normalized uniform measures. The independent orientations $X_j$ are uncorrelated, but the fermions are entangled with them in just such a way that they are always in their instantaneous vacuum.

To realize this state, the fermions must change partners as the pairing field fluctuates, without creating excitations. For example, $s'$ pairs with $F'_5$ for $X=\mathbf e_5$ and with $F'_4$ for $X=\mathbf e_4$. The rotor $s$-wave projector $P_j$ averages over $X_j$ while leaving the fermions untouched. We therefore accompany each change of orientation by a unitary rotation following the occupied fermion states~\cite{Kato}. Transport along different paths can give different Berry phases. These become relative phases in Eq.~\eqref{eq:paired-ground-state}. We fix them so that $|\Psi_0\rangle$ is a global $\mathrm{SU}(5)$ singlet (Sec.~\SMref{matter-d}{2D}).

\section*{Proof of principle}

To see how this works, we first construct an exactly solvable model with links set to the identity. In each generation we place \(\mathrm L\), \(\mathrm R\) and one quantum rotor at each site of the gauge lattice, and \(\mathrm L'\) and \(\mathrm R'\) on a finer lattice of spacing \(a/K\). We interpolate the pairing field between rotors to obtain its value at each fine site. The \(K^3\) fine sites associated with each gauge site share its gauge transformation. Hopping between sites with different partners can reduce the gap. For $K=19$ the variation of the pairing matrix between neighboring fine sites is small enough to preserve the gap (Secs.~\SMref{matter-c}{2C} \& \SMref{matter-d}{2D}).

\lead{Moving the pairs}
In this construction we use a Wilson mass for the $\mathrm L$--$\mathrm R$ mixing. Allowing hopping of arbitrary range, we make the dispersion of $\mathrm L$ exactly linear near zero and arrange for the two mixings of $\mathrm L'$ to act at disjoint momenta. Thus the pairing field affects only $\mathrm R'$ and the higher-momentum modes of $\mathrm L'$. We can follow the vacuum of this gapped sector even as the light fermion energies approach zero. To control the signal velocity we multiply all matter terms independent of $\mathrm L$ by $\delta \ll 1$. Multiplying the Wilson mass by $(1+\delta)/2$ preserves the fermion vacuum and leaves the light speed at unity (Secs.~\SMref{matter-e}{2E} \& \SMref{prop}{9}).

The entangled ground state of Eq.~\eqref{eq:paired-ground-state} suggests a simple way to construct the Hamiltonian. We start with a model in which the fermions and rotors are completely decoupled, then conjugate the Hamiltonian by the unitary that entangles them.

To decouple the fermions from the rotors we simply pair the fermions as if every rotor pointed along $\mathbf e_5$, irrespective of the rotor's actual orientation. Denote the resulting quadratic fermion Hamiltonian, with the rescaling above, by $\mathcal D_0$ and its ground state by $|\Omega_0\rangle$. To favor a completely disordered pairing field we choose the simplest rotor Hamiltonian with a rotationally invariant ground state, \(\delta(1-P_j)\), where \(P_j\) projects onto the \(s\)-wave. Each rotor then has a unique ground state and gap \(\delta\). The ground state of the decoupled system already assigns equal amplitude to every configuration $\mathcal X$ of the pairing field. The fermions, however, are in the same state $|\Omega_0\rangle$ for every configuration. To obtain Eq.~\eqref{eq:paired-ground-state} we need only rotate $|\Omega_0\rangle$ into $|\Omega(\mathcal X)\rangle$ separately for each $\mathcal X$.

Let $V(\mathcal X)$ be the fermion rotation accomplishing this, and $V$ the corresponding unitary on the joint Hilbert space. Conjugating the decoupled Hamiltonian gives
\begin{equation}
 \mathcal D_{\rm ideal}
 = V\big[\mathcal D_0+\delta\sum_j(1-P_j)\big]V^\dagger .
 \label{eq:parent}
\end{equation}
We have obtained the desired entangled ground state without changing a single excitation energy, even though the quadratic fermion Hamiltonians at different $\mathcal X$ generally have different spectra.

To see how the fermions change partners, consider a transition between configurations differing only at site $j$. We have
\begin{equation}
 \langle X'_j|VP_jV^\dagger|X_j\rangle
 =V(\mathcal X')V(\mathcal X)^\dagger.
 \label{eq:transition}
\end{equation}
Acting on $|\Omega(\mathcal X)\rangle$, $V(\mathcal X)^\dagger$ returns the fermions to $|\Omega_0\rangle$ and $V(\mathcal X')$ carries them into $|\Omega(\mathcal X')\rangle$. Thus the fermions change partners in the very transition that turns the rotor, without creating any excitations.

\lead{Finite range and gauge invariance}
Although the vacuum of Eq.~\eqref{eq:paired-ground-state} is a singlet, our choice of $\mathbf e_5$ in constructing the Hamiltonian can split excited multiplets. We restore the symmetry by averaging the interactions over global $\mathrm{SU}(5)$ and the remaining symmetries. To see why this preserves the gap, set aside the decoupled long-wavelength modes of $\mathrm L$. The rotated Hamiltonians all share the same vacuum in the remaining sector. Any state orthogonal to this vacuum costs at least the gap energy for each rotated Hamiltonian and hence for their average.

We must also make the interactions strictly finite in range. The hopping amplitudes decay faster than any inverse power of distance. Together with the gap for a spatially varying pairing field, this allows us to approximate the transformed Hamiltonian by interactions of finite range $M$ in lattice units. We also retain only finitely many angular modes of each rotor. Even a small error per site could overwhelm the energy of a single excitation in a large volume. We therefore bound the truncation error per excited region (Secs.~\SMref{matter-d}{2D}--\SMref{matter-f}{2F} \& \SMref{patch-b}{3B}).

Finally, we gauge $\mathrm{SU}(5)$ by inserting straight link products in the $\mathrm L$ hopping and $\mathrm L$--$\mathrm R$ mixing and parallel transporting the fields in each remaining interaction to a common site (Sec.~\SMref{matter-e}{2E}). Gauging only the subgroup $S(U(3)\times U(2))\simeq[\mathrm{SU}(3)\times\mathrm{SU}(2)\times U(1)]/\mathbb Z_6$~\cite{Tong} with independent couplings gives three generations of Standard Model quarks and leptons (Sec.~\SMref{sm}{8}). We leave the Higgs doublet and its Yukawa couplings to future work.

\lead{Mirror exclusion}
To locate the mirror threshold we first return to the exactly solvable model of Eq.~\eqref{eq:parent} and undo $V$. Near zero momentum the charged flavors in the $(\mathrm R,\mathrm L')$ basis have one-particle Hamiltonian before rescaling
\begin{equation}
 \begin{pmatrix}
 \boldsymbol\sigma\cdot k & b_0\\
 b_0 & -v\boldsymbol\sigma\cdot k
 \end{pmatrix},
 \label{eq:mix}
\end{equation}
where $b_0$ is the Dirac mass and $v<1$ the speed of $\mathrm L'$. The unequal speeds shift the minimum to nonzero momentum. We choose $b_0$ so that this minimum lies within the region of linear dispersion and below all competing mirror excitations (Sec.~\SMref{patch-b}{3B}). Minimizing over continuous momenta and restoring the factor of $\delta/a$ gives
\begin{equation}
 E_{\rm mir}=\frac{\delta b_0}{a}\frac{2\sqrt v}{1+v}.
 \label{eq:edge}
\end{equation}

With dynamical gauge fields, virtual mirror pairs can dress even the vacuum, while a single real mirror spread over the box can have arbitrarily small density. We call a band free of real mirrors if we can remove the virtual dressing by a single gauge-invariant change of basis $\mathcal U_{\rm dec}$ that barely affects local observables and brings every state in the band to the form
\begin{equation}
 \langle U|\mathcal U_{\rm dec}|\Psi\rangle
 =|\psi_{\rm light}(U)\rangle\otimes
 |\Omega_{\rm rest}(U)\rangle .
 \label{eq:mirror-factorization}
\end{equation}
At fixed gauge field $U$ only the long-wavelength modes of $\mathrm L$ can differ between states. All other matter occupies a common vacuum. The transformed wave function has support only at small gauge curvature.

For $\mathrm{SU}(5)$ at sufficiently small fixed $g_0>0$ we prove this through $0.995E_{\rm mir}$ for every even $n>2M$. The key to a volume-independent bound is to show that the energy saved by removing an excitation locally covers the costs of screening the charge left behind and disturbing the electric field (Sec.~\SMref{patch}{3}).

\lead{Creating a mirror}
To bound the threshold from above we create a mirror and neutralize its gauge charge with a light antifermion. To ensure that light particles alone cannot produce the same signal we use different generations, smearing $\mathrm R_1^\dagger$ and $\mathrm L_2$ and transporting them to a common site. In Eq.~\eqref{eq:mirror-factorization}, $\mathrm R_1^\dagger$ takes the common vacuum to an orthogonal state by reversing its first-generation fermion parity. $\mathrm L_2$ cannot undo this change. Thus the bilinear has vanishing matrix elements between factorized states and negligible ones between the original states. We find appreciable spectral weight near $E_{\rm mir}+\sqrt3\pi/L$, where the second term is the minimum free antifermion energy (Sec.~\SMref{patch-probe}{3F}). The mirror-free band cannot extend through this peak. For $LE_{\rm mir}\ge10^3$ both bounds lie within $1\%$ of $E_{\rm mir}$. 

For the following finite-volume tests we hold $L$ fixed and halve $a$ ten times, keeping the matter Hamiltonian fixed in lattice units and prescribing one-loop running of the bare couplings (Sec.~\SMref{compact-b}{1B}). On this sequence we also prove the lower bound on the mirror threshold for the Standard Model subgroup.

\lead{The physical spectrum}
Even in the absence of mirrors, the light fields could form additional bound states. We therefore compare the low-energy spectrum with that of three Weyl generations and transverse gauge waves coupled to spatially uniform gauge potentials~\cite{LusBox,vanBaalF}. Even a flat connection can shift fermion momenta in a finite box. On each lattice we order the energies in each symmetry sector, counting multiplicities, and bound the difference between corresponding low-lying levels by much less than $1/L$ (Sec.~\SMref{band}{4}).

Where the spectrum is dense, an additional level could escape detection. Consider instead a shortest allowed fermion momentum $\mathbf p=\pi(1,1,1)/L$. At total momentum $3\mathbf p$ three free Weyl fermions minimize their energy by each carrying momentum $\mathbf p$. We isolate the corresponding states on every lattice and find exactly the predicted 54 singlets for $\mathrm{SU}(5)$ and 252 for the Standard Model subgroup (Secs.~\SMref{spin}{5} and \SMref{sm}{8}).

\lead{Handedness}
A chiral theory and its reflection have identical energies but opposite helicities. To distinguish them we exploit the $2\pi/3$ lattice rotation about the body diagonal $\mathbf p$. For three particles of equal helicity, both total helicities $\pm3/2$ give the same phase $-1$. We use generation charges and parities to select a unique state in each theory corresponding to two particles and one antiparticle and find the rotation phase $e^{i\pi/3}$ relative to the vacuum, as predicted for total helicity $-1/2$. At fixed charges the reflected theory would give $e^{-i\pi/3}$ (Secs.~\SMref{spin}{5} and \SMref{sm}{8}).

\lead{Fermion doubling}
The interacting generalization of the Nielsen--Ninomiya argument~\cite{Sh93,Sh93Long} treats the inverse fermion propagator at zero frequency as a one-particle Hamiltonian. Were it regular throughout the Brillouin zone, our left-handed fermions would necessarily have massless right-handed partners. Zeros of the propagator evade this conclusion by rendering its inverse singular without introducing additional particle poles.

As emphasized by Golterman and Shamir~\cite{GS,GS2}, such zeros can disappear upon enlarging the set of interpolating fields. Indeed, with links set to the identity in infinite volume, adding $\mathrm R$ to $\mathrm L$ removes the propagator zeros at all seven would-be doubler momenta. At the Weyl crossing itself, however, some eigenvalues of the enlarged propagator tend to zero while others diverge.

Can we eliminate all the zeros by a better choice of fields? Reader, we cannot. At fixed $\mathrm{SU}(5)$ weight the net Berry flux of the Weyl poles forces the inverse propagator to be singular for any finite set of local fermion fields, including composites, that resolves both spin amplitudes of each of the three generations. Thus our chiral spectrum evades fermion doubling without violating the generalized Nielsen--Ninomiya theorem (Sec.~\SMref{gs}{6}).

\lead{Vacuum polarization}
Propagator zeros raise the concern that the gapped mirrors could contribute to screening with the wrong sign~\cite{Ghost}. We compute the full matter current~\cite{Optical} by varying the gauge links, including those in the interactions that rearrange the pairs. With links set to the identity in infinite volume we recover the logarithmic screening coefficient of three Weyl generations. The static transverse polarization vanishes at long wavelengths, excluding a Higgs mass from pairing in this limit~\cite{SWZ}. With dynamical links on our finite sequence of lattices, selected particle--hole excitations carry the predicted current strengths in every gauge factor (Sec.~\SMref{gs}{6}).

\lead{Anomalies}
Reversing the chirality of the light fermions leaves their contribution to screening unchanged but reverses the sign of anomalous fermion production. The $\mathrm{SU}(5)$ gauge anomaly cancels, while pairing explicitly breaks the fermion number symmetry anomalous in the continuum~\cite{Banks91,GSn}. Fermion number changes by the right amount and with the right sign. In the continuum a gauge cycle of unit topological charge produces three fermions in the $\mathbf{10}$ and one in the $\overline{\mathbf5}$ per generation. To realize such a cycle with dynamical gauge fields, we prepare a gauge-invariant wave packet centered on classical electric and magnetic fields. Under our Hamiltonian its center executes the cycle without external sources. At weak coupling the energy of the gauge fields far exceeds the mirror threshold. Counting particles and holes in low-energy orbitals of the Weyl Hamiltonian well below this threshold, we find with high probability precisely the predicted net gain. In a control cycle of zero topological charge equally many levels cross zero, but as many cross downward as upward, giving no net change (Sec.~\SMref{anomaly}{7}).

To confirm that the Dirac sea has surrendered these twelve fermions without leaving any holes behind, we prescribe the same gauge cycle on a much larger lattice and traverse it slowly enough to follow the entire matter state. After closing the cycle by a gauge transformation, we recover to high accuracy the original ground state with precisely these twelve fermions added (Sec.~\SMref{anom-control}{7E}).

In the Standard Model subgroup the global $\mathrm{SU}(2)$ anomaly cancels~\cite{Wit82}. The same unit-charge cycle now combines weak, color and hypercharge fluxes. We can identify the four levels crossing upward per generation as three quarks and a lepton, giving $\Delta B=\Delta L_{\rm lep}=3$ (Sec.~\SMref{sm}{8}).

\lead{Approximate microcausality}
Finite-range interactions alone do not ensure that signals propagate at or below the speed of light~\cite{LR}. For both gauge groups on our finite sequence of lattices we bound the commutator of two local gauge-invariant observables of unit norm and even fermion parity. Acting on a normalized low-energy state, the commutator has norm $\ll1$ outside the light cone enlarged by a small fraction of $L$, for times $|t|\le L$ (Sec.~\SMref{prop}{9}).

\section*{A practical construction}

To see why our proof of principle is so impractical, consider the three-fermion state we used to test handedness. The same factor $\delta\ll1$ that helps us control the speed of propagation also lowers the mirror threshold [Eq.~\eqref{eq:edge}]. Fitting this state below threshold takes some $10^{45}$ sites per side, with thousands of auxiliary sites per gauge site.

Thus far we have let the demands of the proof dictate the scales in our Hamiltonian. We now revisit these choices with an eye toward simulation. We retain the same mechanism for gapping the mirrors and subject the resulting theory to many of the same tests, relying on a combination of analytic and numerical arguments where we can no longer give rigorous bounds.

\lead{Raising the mirror threshold}
We dispense with the slowdown. Near zero momentum $\mathrm R$ acquires a Dirac mass by mixing with $\mathrm L'$, while at the would-be doubler momenta it must mix with $\mathrm L$. We can keep $\mathrm R$ heavy throughout the Brillouin zone by continuously rotating its mass partner from one to the other.

For the charged flavors at zero gauge field define
\begin{equation}
 \begin{aligned}
 \mathrm B&=\cos\theta\,\mathrm L'+\sin\theta\,\mathrm L,\\
 \mathrm C&=\sin\theta\,\mathrm L'-\cos\theta\,\mathrm L,
 \end{aligned}
 \label{eq:practical-partners}
\end{equation}
where $\theta$ increases smoothly from zero to $\pi/2$ with $|k|$. We give the Dirac fermion $(\mathrm B,\mathrm R)$ the dispersion
\begin{equation}
 a^2 E_{\rm D}^2=1+2\sum_i(1-\cos k_i).
 \label{eq:practical-dirac}
\end{equation}
Thus the Dirac fermion costs at least $1/a$. Near zero momentum $\mathrm C=-\mathrm L$ gives the light Weyl fermion, with unit speed at the origin. As $|k|$ increases, $\mathrm C$ becomes entirely $\mathrm L'$ before mixing with $\mathrm R'$ to lift the remaining doublers (Sec.~\SMref{practical-branches}{11B}).

\lead{Spacing the rotors}
What matters for the gap is how much the pairing field changes over a fermion hop. We can just as well move the rotors farther apart as put the fermions closer together. Taking $n\ge8$ divisible by four, we put the rotors of each generation on a cubic lattice of spacing $4a$. The primed fermions now occupy a face-centered cubic lattice with just four sites per gauge site. Including spin and all three generations gives $948$ complex fermion modes per gauge site (Sec.~\SMref{practical-fields}{11A}).

To determine the pairing of $\mathrm R'$ in Eq.~\eqref{eq:pair} we parallel transport the orientations at the corners of the enclosing cube to the gauge site at which the fermion transforms, then interpolate between them. Since paths enclosing flux can give different answers, we fix the order of coordinate steps for each generation.

\lead{The paired vacuum}
Even with a gap for every configuration of the pairing field, the energy of the filled sea could favor alignment of the rotors. In Eq.~\eqref{eq:parent} we avoided this problem by borrowing the entire spectrum of a single reference configuration. Here we need only make the vacuum energy independent of $X$.

Consider first a fixed gauge field with vanishing plaquette curvature. As before, we bound the variation of the pairing field over a hop and show that the modes sensitive to $X$ remain gapped. Within this sector we keep the wave functions fixed and move all negative levels to $-\Lambda/a$ and all positive levels to $+\Lambda/a$, with $\Lambda>1$. This preserves the paired vacuum while making its energy independent of the rotor orientations.

Whenever a rotor turns we rotate the fermions along with it, choosing the phases so that a closed sequence of moves returns the vacuum to itself. Thus a change of orientation takes one paired vacuum into another. On a state $f(\mathcal X)|\Omega(\mathcal X)\rangle$ the only effect of averaging over orientations with these accompanying rotations is to average the wave function $f$. The rotor Hamiltonian reduces to
\begin{equation}
 H_{\rm rot}=\frac{2}{a}\sum_j(1-P_j).
 \label{eq:practical-rotors}
\end{equation}
The constant wave function $f=1$ gives precisely Eq.~\eqref{eq:paired-ground-state}. We keep all angular modes of the rotors. In a flat background all matter excitations below $1/a$ are built from the desired Weyl branch (Sec.~\SMref{practical-flat}{11F}). On a $32^3$ lattice with the gauge field set to zero, the three fermions of our handedness test now cost only about half the Dirac mass.

In a general gauge field a level could cross zero. We therefore smooth the step from $-\Lambda/a$ to $+\Lambda/a$ inside the gap, leaving the spectrum in a flat background unchanged. We retain the spatial tails of the interactions, which fall off faster than any inverse power of distance. Gauge invariance and unitarity remain exact (Sec.~\SMref{practical}{11}).

\lead{Rotors and mirrors}
We now let the gauge field fluctuate. On a $32^3$ lattice at $g_0=0.01$ our weak-coupling estimates suggest that the pairing field remains disordered. Starting from a product of rotor $s$-waves, we find that a weak polarization at any lattice momentum raises the energy in our effective rotor Hamiltonian. In a fitted rotor Hamiltonian a two-rotor singlet correlator decays at nearly the rate expected for independent rotors (Sec.~\SMref{prrotor}{12}).

To see what becomes of the $\mathrm R'$ mirrors, we first switch off their pairing. Even then, at zero gauge field a mirror and a light antifermion on our $32^3$ lattice would cost too much energy to appear in our low-energy window. We therefore enlarge the box to $128^3$. With pairing restored, we hold the paired bands at their flat-background energies and ask whether fluctuations of the paired vacuum can bring appreciable spectral weight back into this window. Our estimates of the Euclidean correlator suggest that most of the surviving weight lies at high energies. In a periodically repeated cell we again find strong suppression of the mirror signal, while the change in vacuum weights scarcely affects the normalized correlator of two light fermions. We also find little evidence for localized light mirrors, though rare fluctuations limit the precision of this test (Sec.~\SMref{prmirror}{13}).

\lead{A chiral gauge interaction}
Back on the $32^3$ lattice we can test the coupling of the light fermions to the gauge field without assuming that the mirrors decouple. In the interacting vacuum we probe the current by varying the gauge links in the $\mathrm L$ hopping term alone. At low energies we find the expected left-handed sign in both representations (Sec.~\SMref{prwave-current}{14B}).

To see this interaction in real time we study the mixing of a transverse gauge wave with a nearly degenerate fermion--antifermion pair. Interference between the pair initially present and the pair produced by the wave gives a signal linear in $g_0$. Assuming the heavy sector decouples, we find that reversing the chirality of the light fermions changes the sign of the interference for polarization normal to the plane of the outgoing momenta but leaves the in-plane signal unchanged. For both polarizations the tree-level conversion matrix elements agree in magnitude with their continuum values at the same volume to within $5\%$ (Sec.~\SMref{prwave}{14}).

\lead{Propagation and recoil}
Having dispensed with the slowdown, we check the propagation of a localized disturbance. At leading order with the uniform gauge modes fixed, the first arrival agrees with the continuum waveform to within a few percent in rms norm (Sec.~\SMref{prwave-propagation}{14E}). The uniform modes play an important role in recoil. They can absorb energy from a fermion--antifermion pair without changing either particle's lattice momentum. Freezing them substantially reduces the energy loss we predict for the pair (Sec.~\SMref{prrecoil}{15}).

\lead{Anomalous fermion production}
We return finally to the Dirac sea. For prescribed $\mathrm{SU}(5)$ gauge cycles of topological charge $\nu$ we find the predicted net gains of $9\nu$ light fermions in the $\mathbf{10}$ and $3\nu$ in the $\overline{\mathbf5}$ over three generations. A control cycle at $\nu=0$ gives no net gain despite having as many zero crossings as at $\nu=1$. Interestingly, we predict the same counts even if we switch off the $\mathrm R'$ pairing. Fermion number is then conserved, so every fermion gained in the measured orbitals must be lost elsewhere. These measurements test the spectral flow of the light fermions. Whether the Dirac sea surrenders them without leaving holes, as we demonstrated for our proof of principle, remains to be established for this construction.

For the Standard Model subgroup we dispense with the external drive and prepare a pulse of $\mathrm{SU}(2)_L$ radiation. On three successively finer lattices we find that after one light-crossing time the spatial gauge field is again close to a pure gauge, now of winding number one. The anomaly alone cannot tell us how much of the resulting charge a detector will see. On a still finer $192^3$ lattice a leading semiclassical calculation ($g_0\to0$) gives a probability of about $80\%$ for finding $B=L_{\rm lep}=3$ in the four lowest momentum shells (Sec.~\SMref{prwind}{16}).

While these tests are by no means comprehensive, they give us confidence that our approach may be relevant to studying chiral gauge theories in real time on lattices of practical size.

\section*{Conclusions}
We have presented a Hamiltonian lattice formulation of chiral gauge theories in \(3+1\) dimensions, providing both a rigorous proof of principle and a plausible starting point for real-time simulations. \\

\begin{acknowledgments}
\lead{Acknowledgments}
I'd like to thank Maarten Golterman, James Lee, Herbert Neuberger, Yigal Shamir, Shu-Heng Shao, and (especially) Dan Roberts for useful conversations. \\
\end{acknowledgments}

\lead{AI Use Disclosure}
The results in this manuscript were obtained with the extensive assistance of GPT-Ada, the first model in the OpenAI Voyager program. AI-derived results were validated through a combination of analytic and numerical work. The main manuscript was primarily human-written and AI-edited, while the supplement was primarily AI-written and human-edited.

\expandafter\nocite\expandafter{\SMOnlyRefs}
\bibliography{references}
\fi

\ifnum\OutputMode=1\relax\else
\clearpage
\onecolumngrid
\setcounter{page}{1}
\renewcommand{\thepage}{S\arabic{page}}
\setcounter{section}{0}
\setcounter{secnumdepth}{2}
\setcounter{equation}{0}
\setcounter{figure}{0}
\setcounter{table}{0}
\renewcommand{\thesection}{S\arabic{section}}
\renewcommand{\thesubsection}{\Alph{subsection}}
\renewcommand{\theequation}{S\arabic{equation}}
\renewcommand{\thefigure}{S\arabic{figure}}
\renewcommand{\thetable}{S\arabic{table}}
\setlength{\emergencystretch}{1em}
\raggedbottom
\linespread{0.92}\selectfont
\newcommand{\SMdisplays}{%
  \abovedisplayskip=3.1pt plus 2pt minus 1.5pt
  \belowdisplayskip=\abovedisplayskip
  \abovedisplayshortskip=1.5pt plus 2pt minus 1pt
  \belowdisplayshortskip=\abovedisplayskip}
\expandafter\def\expandafter\normalsize\expandafter{\normalsize\SMdisplays}
\SMdisplays
\makeatletter
\renewcommand\section{\@startsection{section}{1}{\z@}%
  {14pt plus 4pt minus 2pt}{7pt}{\normalfont\small\bfseries\centering}}
\renewcommand\subsection{\@startsection{subsection}{2}{\z@}%
  {10pt plus 3pt minus 2pt}{5pt}{\normalfont\small\bfseries\centering}}
\makeatother
\frenchspacing
\spaceskip=.285em plus .15em minus .095em
\setlength{\jot}{1.4pt}
\allowdisplaybreaks[1]
\setlength{\columnsep}{13pt}
\addtolength{\textheight}{18pt}

\pdfbookmark[0]{Supplemental Material}{SupplementStart}
\hypertarget{supp.start}{}
\begin{center}
{\large\bfseries Supplemental Material for\\[3pt]\PaperTitle\par}
\medskip
\Byline
\end{center}
\makeatletter
\def\p@subsection{\thesection}
\newcommand{\SupplementSection}[2]{%
  \section{#1}\def\@currentlabelname{#1}\label{#2}}
\makeatother
\newcommand{\ContentsEntry}[1]{%
  \noindent\hyperref[#1]{\makebox[2.6em][l]{\ref*{#1}.}\nameref*{#1}}%
  \nobreak\hspace{0.4em}\dotfill\hspace{0.4em}\hyperref[#1]{\pageref*{#1}}\par}
\begin{center}
\begin{minipage}{0.94\textwidth}\small
\begin{center}\small\bfseries CONTENTS\end{center}
\smallskip\setlength{\baselineskip}{12.9pt}
\noindent\textit{I. Proof of principle}\par
\ContentsEntry{sec:compact}
\ContentsEntry{sec:matter}
\ContentsEntry{sec:patch}
\ContentsEntry{sec:band}
\ContentsEntry{sec:spin}
\ContentsEntry{sec:gs}
\ContentsEntry{sec:anomaly}
\ContentsEntry{sec:sm}
\ContentsEntry{sec:prop}
\ContentsEntry{sec:scales}
\smallskip
\noindent\textit{II. Practical construction}\par
\ContentsEntry{sec:practical}
\ContentsEntry{sec:prrotor}
\ContentsEntry{sec:prmirror}
\ContentsEntry{sec:prwave}
\ContentsEntry{sec:prrecoil}
\ContentsEntry{sec:prwind}
\smallskip
\noindent\textit{III. Physical interpretation}\par
\ContentsEntry{sec:continuum}
\end{minipage}
\end{center}
\begin{center}
\begin{minipage}{.94\textwidth}
\small
\begin{center}
\textbf{Two choices of the matter interaction}
\end{center}
In both constructions the gauge field lives on a cubic lattice of spacing $a$. To limit the change in the orientation of the pairing field over a fermion hop, we can put the auxiliary fermions closer together or the rotors farther apart. The table compares the coarsest lattice in the proof with the lattice used to study pair production and recoil, both for $\mathrm{SU}(5)$.

\begin{center}
\renewcommand{\arraystretch}{1.18}
\begin{tabular}{@{}l@{\qquad}l@{\qquad}l@{}}
\hline\hline
 & \textbf{Proof of principle} & \textbf{Practical construction} \\
\hline
Hamiltonian & Eqs.~\eqref{eq:mat-assembled}, \eqref{eq:mat-full} & Eqs.~\eqref{eq:pr-H}, \eqref{eq:pr-h}, \eqref{eq:pr-reset} \\
Sites per side & $1.67\times10^{45}$ & $32$ \\
Bare coupling & $10^{-424}$ & $0.01$ \\
Rotor spacing within a generation & $a$ & $4a$ \\
Auxiliary positions per site & $19^3$ & $4$ \\
Complex fermion modes per site & $1\,317\,108$ & $948$ \\
Spatial range & Finite & Rapidly decreasing tails \\
\hline\hline
\end{tabular}
\end{center}
The mode count includes both components of each spinor, all three generations and the auxiliary fermions. Each generation contributes $60$ modes per gauge site and $64$ per auxiliary position. In the practical example there are $3(32/4)^3=1536$ quantum rotors. Both constructions retain the full gauge field Hilbert space.

\medskip
In the proof a single change of basis puts the entire low-energy band into a common mirror vacuum at almost every allowed link field while barely changing local measurements. A gauge singlet made of a mirror fermion and a light hole then bounds the threshold from above. In the practical construction we first turn off pairing to see whether the same kind of probe can detect an unpaired fermion. With all links set to unity the unpaired mirror and its light spectator together cost more than the upper edge $0.54/a$ of our window on the $32^3$ lattice. The line falls inside on the $128^3$ lattice (Sec.~\ref{sec:prmirror}).

\medskip
To follow the proof of the gap, start with the criterion in Sec.~\ref{sec:patch-a}. Sections~\ref{sec:patch-b} and~\ref{sec:patch-c} give the cost of an excitation at fixed links. Section~\ref{sec:patch-d} bounds the energy that can be gained by leaving unscreened charge behind when the excitation is removed. Section~\ref{sec:patch-e} uses both bounds to exclude mirrors from the entire low-energy band. The converse test in Sec.~\ref{sec:patch-probe} locates spectral weight incompatible with this common vacuum.

\medskip
The two sets of calculations are largely independent. For the practical construction one can go directly to Sec.~\ref{sec:practical}. We use the gauge conventions of Sec.~\ref{sec:compact-a} and the spin and flavor contractions of Sec.~\ref{sec:matter-c} throughout.
\end{minipage}
\end{center}

\clearpage

\begin{center}
\small
\textbf{Scope of the results}\par\smallskip
\begin{minipage}{.96\textwidth}
In the proof of principle (Secs.~\ref{sec:compact}--\ref{sec:scales}) we use the same matter interaction in lattice units for both gauge groups. Section~\ref{sec:matter-e} gives the complete Hamiltonian in Eqs.~\eqref{eq:mat-assembled} and~\eqref{eq:mat-full}. Section~\ref{sec:scales} verifies the common parameter choice. We denote the minimum of the ideal mirror dispersion by $E_{\rm mir}$, the bare $\mathrm{SU}(5)$ coupling by $g_0$ and the box length by $L=na$ for $n$ sites per side. The integer $M$ bounds the interaction range in lattice steps.
\end{minipage}\par\medskip
\begin{tabular}{@{}p{.24\textwidth}p{.285\textwidth}p{.39\textwidth}@{}}
\hline\hline
\textbf{System} & \textbf{Parameters} & \textbf{Results}\\[3pt]\hline
\raggedright Matter at identity links &
\raggedright Infinite volume at fixed spacing, with global $\mathrm{SU}(5)$ symmetry and no Gauss projection &
\raggedright Weyl poles in the infrared scaling limit, propagator zeros, screening and the static transverse response (Sec.~\ref{sec:gs}).\tabularnewline[6pt]
\raggedright Dynamical $\mathrm{SU}(5)$ &
\raggedright Fixed $0<g_0\le10^{-424}$, all even $n>2M$ &
\raggedright Mirror exclusion through $0.995E_{\rm mir}$ and an upper bound of $1.002E_{\rm mir}+\sqrt3\pi/L$ from singlet spectroscopy (Sec.~\ref{sec:patch}).\tabularnewline[6pt]
\raggedright Dynamical $\mathrm{SU}(5)$ and the Standard Model group &
\raggedright Finite sequence at fixed box size. We halve the spacing and adjust the bare couplings as in Sec.~\ref{sec:compact-b}. &
\raggedright Mirror exclusion, ordered energies, resolved three-fermion multiplets, handedness, discrete line strengths in the matter current, net light fermion number in prepared flux cycles and approximate microcausality (Secs.~\ref{sec:patch}--\ref{sec:prop}).\tabularnewline[5pt]
\raggedright Prescribed links &
\raggedright Slow cycle on a larger torus &
\raggedright Four particles per generation added to the original matter ground state, with a norm bound (Sec.~\ref{sec:anom-control}).\tabularnewline
\hline\hline
\end{tabular}

\par\medskip
\begin{minipage}{.96\textwidth}
For the practical Hamiltonian we first determine the spectrum at flat links. To go beyond this limit we use different approximations for different observables. The reference lattice has bare $\mathrm{SU}(5)$ coupling $g_0=0.01$. The flux cycles and pulse in the last row probe large gauge fields.
\end{minipage}\par\smallskip
\begin{tabular}{@{}p{.24\textwidth}p{.285\textwidth}p{.39\textwidth}@{}}
\hline\hline
\textbf{Test} & \textbf{Fields retained} & \textbf{Interpretation}\\[3pt]\hline
\raggedright Matter spectrum (Sec.~\ref{sec:practical}) &
\raggedright Fixed flat links, quantum rotors &
\raggedright Only excitations of the light branch below $1/a$.\tabularnewline[4pt]
\raggedright Spectroscopy (Secs.~\ref{sec:prrotor} and \ref{sec:prmirror}) &
\raggedright Fluctuating rotors with approximate vacuum weights &
\raggedright Tests for ordering and light scalar or mirror excitations. The mirror singlet energy includes its spectator. We retain the vacuum phase in a repeated cell.\tabularnewline[4pt]
\raggedright Light current (Sec.~\ref{sec:prwave}) &
\raggedright Response of the $\mathrm L$ hopping in a singlet with a static charge &
\raggedright Spectral moments estimate the strength and sign of the low-frequency response for a smeared fermion.\tabularnewline[4pt]
\raggedright Conversion and recoil (Secs.~\ref{sec:prwave} and \ref{sec:prrecoil}) &
\raggedright Light particles and gauge waves coupled to quantum uniform modes &
\raggedright Filtered conversion and recoil assume separation of the heavy sector. The slab response keeps all frequencies at leading order with fixed uniform modes.\tabularnewline[4pt]
\raggedright Fermion number (Sec.~\ref{sec:prwind}) &
\raggedright Prescribed flux cycles or a classical $\mathrm{SU}(2)$ pulse &
\raggedright Light fermion counts, also tested with pairing off. The pulse calculation is at leading semiclassical order and zero temperature.\tabularnewline
\hline\hline
\end{tabular}\par\medskip
\textbf{Notation for the proof of principle}\par\smallskip
\begin{tabular}{@{}l@{\qquad}l@{}}
\hline\hline
$a,\ n,\ L=na$ & Lattice spacing, sites per side and box length\\
$n_b,\ x$ & Initial number of sites per side and common scale of the bare couplings\\
$g_{0f},\ e_f,\ b_f$ & Bare coupling, electric coefficient and magnetic coefficient for factor $f$\\
$\mathrm L,\ \mathrm R,\ \mathrm L',\ \mathrm R'$ & Light field, mirror field and two auxiliary fermion fields\\
$s',\ T',\ F'$ & Singlet, $\mathbf{10}$ and $\overline{\mathbf5}$ components of $\mathrm R'$\\
$(T,F),\ (t,f)$ & Light particles in $\mathbf{10},\overline{\mathbf5}$ and their respective holes\\
$F_{\rm kin},\ d$ & Kinetic and mixing functions for $\mathrm L$\\
$K,\ M$ & Fine steps per coarse spacing and range bound in coarse lattice steps\\
$R,\ N$ & Order of matching at zero momentum and initial lattice side $N=n_b$\\
$b_0,\ \delta$ & Unscaled $\mathrm R$--$\mathrm L'$ mixing and common factor for the mirror and auxiliary energies\\
$N_{\rm def}$ & Number of sites outside their reference states in the transformed basis\\
$\gamma=aE_{\rm mir},\ \epsilon$ & Predicted mirror threshold in lattice units and relative tolerance of the lower bound\\
\hline\hline
\end{tabular}\par\medskip
\begin{minipage}{.96\textwidth}
We quote energies in box units $LE$ unless indicated. In lattice units the same energy is $aE=LE/n$. The corresponding time units are $L$ and $a$. With right-handed axes our left-handed Weyl Hamiltonian is $-\boldsymbol\sigma\cdot p$ at momentum $p$, where $\boldsymbol\sigma$ denotes the Pauli matrices.
\end{minipage}
\end{center}

\clearpage
\twocolumngrid

\SupplementSection{Hamiltonian, physical states and common parameters}{sec:compact}

For the proof of principle we gauge either the full $\mathrm{SU}(5)$ symmetry of the matter Hamiltonian or its Standard Model subgroup. We first specify the gauge dynamics and physical Hilbert space, then choose a common set of scales at which to test the spectrum.

\subsection{Physical Hilbert space and Hamiltonian}\label{sec:compact-a}

To impose Gauss's law we need the transformation properties of the links and matter fields. We use $\hbar=c=1$. The spatial lattice is a cube of side $L=na$ with spacing $a$ and an even number $n$ of sites per side. Bosons are periodic and fermions antiperiodic in each direction. We label the sites by $j\in(\mathbb Z/n\mathbb Z)^3$ and write $\hat\imath$ for a unit step along axis $i=1,2,3$. The matrix $U_{ji}$ on link $\ell=(j,i)$ transports a field from $j+\hat\imath$ to $j$. Reversing the path inverts the matrix.

The link group $G$ is either $\mathrm{SU}(5)$ or the block diagonal subgroup $S(U(3)\times U(2))$ whose two blocks have joint determinant one. We write $\rho:G\to\mathrm{SU}(5)$ for the identity or the subgroup inclusion, respectively. Thus $\rho U$ acts on the same matter representations in either theory.

In the proof of principle each generation $A=1,2,3$ has a space $\mathcal K_{j,A}$ at site $j$ given by the tensor product of a fermion Fock space and a finite bosonic space. The left-handed field $\mathrm L$ and its right-handed mirror $\mathrm R$ transform as $\mathbf{10}\oplus\overline{\mathbf5}$, the auxiliary fermions $\mathrm L',\mathrm R'$ as $\mathbf1\oplus\mathbf{10}\oplus\overline{\mathbf5}$. The pairing field $X_{j,A}\in S^9\subset\mathbb C^5$ transforms in the fundamental. Its orientation determines which $\mathrm R'$ flavors pair. We will show that the rotor supplies no independent light degree of freedom in the mirror-free band.

In the proof we keep only finitely many angular modes of each quantum rotor. Polynomial wave functions of $X_{j,A}$ span the active part of the bosonic space. Sections~\ref{sec:matter-a} and~\ref{sec:matter-e} specify the full bosonic space, the positions of the auxiliary fermions and the rotor dynamics. In the practical construction the rotors occupy a coarser lattice and we retain their full Hilbert spaces (Sec.~\ref{sec:practical-fields}).

\paragraph{Gauss's law.}
Gauss's law relates the values of the matter wave function $\Psi(U)$ at gauge-equivalent link configurations $U$. Before imposing it the Hilbert space is
\begin{equation}
 L^2(G^{3n^3},dU)\otimes
 \mathop{\widehat\bigotimes}_{j,A}\mathcal K_{j,A},
 \label{eq:compact-space}
\end{equation}
where $dU$ is normalized product Haar measure on the $3n^3$ positively oriented links. The graded tensor product makes odd operators on distinct factors anticommute.

A gauge transformation rotates all the matter at a site together with the ends of the links meeting there. Let $D_j$ be the $\mathrm{SU}(5)$ action on all three generations at $j$. For independent rotations $k_j\in G$, Gauss's law requires
\begin{align}
 (kU)_{ji}&=k_jU_{ji}k_{j+\hat\imath}^{-1},\nonumber\\
 \Psi(kU)&=D(\rho k)\Psi(U),\qquad
 D(\rho k)=\prod_jD_j(\rho k_j).
 \label{eq:compact-gauss}
\end{align}
Equivalently, each generator of joint link and matter rotations annihilates a physical state. By Haar invariance, averaging $D(\rho k)\Psi(k^{-1}U)$ over the rotations projects orthogonally onto the physical subspace. The projections at adjacent sites commute because the two rotations act on opposite ends of the shared link.

\paragraph{Electric energy and generator normalization.}
To relate the electric energy to the bare coupling $g_{0f}$ we must fix the normalization of the generators of each Lie algebra factor $f$. We use $f=5$ for $\mathrm{SU}(5)$ or $f=Y,2,3$ for hypercharge, weak isospin and color. In lattice units the electric energy of factor $f$ on link $\ell$ is $-e_f\Delta_{\ell f}/2$. Here $\Delta_{\ell f}$ sums squared derivatives along an orthonormal basis, whereas the generators multiplying $g_{0f}$ have squared length $m_f$. Thus $e_f=m_f g_{0f}^2$.

For $\mathrm{SU}(5)$ the squared length of a Hermitian generator $t$ is $\operatorname{tr}(t^2)/5$ in the fundamental representation. The generators $t^\alpha$ of the Letter, normalized by $\operatorname{tr}(t^\alpha t^\beta)=\delta^{\alpha\beta}/2$ for $\alpha,\beta=1,\ldots,24$, thus have squared length $m_5=1/10$. The electric field $E_\ell^\alpha$ is $-i$ times the derivative along $U_\ell\mapsto e^{ist^\alpha}U_\ell$ at $s=0$. It follows that
$\sum_\alpha(E_\ell^\alpha)^2=-m_5\Delta_{\ell 5}$.

For the subgroup we write $U=\operatorname{diag}(U_{(3)},U_{(2)})$ and use squared length $\operatorname{tr}(t^2)/6$ in the six-dimensional representation $U\oplus\det U_{(2)}$. The hypercharge generator on the original two blocks is $Y=\operatorname{diag}(-1/3,-1/3,-1/3,1/2,1/2)$. The determinant component has hypercharge $+1$. We use this six-dimensional representation to define the gauge energy directly on the quotient group, with independent couplings for the three factors (Sec.~\ref{sec:sm-a}). The matter continues to transform in the original representations. The generators of each simple factor have trace square $1/2$ in its fundamental representation.

\paragraph{Energy subtractions.}
To compare the lattice levels with the low-energy theory we subtract two vacuum energies computed at identity links. Let $\mathcal D_A[\rho U]$ be the matter Hamiltonian of generation $A$ in lattice units. For each generation we subtract the lowest eigenvalue $E_{\rm m}$ of $\mathcal D_A[1]$ before Gauss projection. We also subtract the zero-point energy $Z$ of transverse gauge waves in box units. Both subtractions cancel from excitation energies.

Let $V_G(U_p)$ be the magnetic energy in lattice units of the ordered link product $U_p$ around plaquette $p$. Adding the matter interaction to the Hamiltonian gauge theory of Ref.~\cite{KS} and counting each link and plaquette once gives, in box units,
\begin{align}
 \mathcal H=LH={}&-\tfrac n2\sum_{\ell,f}e_f\Delta_{\ell f}
      +n\sum_p V_G(U_p)-Z \nonumber\\
 &+n\sum_{A=1}^3\left(\mathcal D_A[\rho U]-E_{\rm m}\right),
 \label{eq:compact-H}\\
 Z={}&(\dim G)\sum_q 2n\sqrt{\sum_i\sin^2(q_i/2)} .
 \nonumber
\end{align}
The factors of $n$ convert lattice energies $aE$ to box energies $LE$. In $Z$ each nonzero momentum $q\in2\pi\mathbb Z^3/n$ modulo $2\pi$ contributes two transverse oscillators per generator at unit bare wave speed.

\paragraph{Magnetic energy.}
For $\mathrm{SU}(5)$ a positive coefficient $b_5$ sets the cost of displacing a plaquette from the identity,
\begin{equation}
 V_G(U)=b_5\,[1-\operatorname{Re}\operatorname{tr} U/5].
 \label{eq:compact-mag}
\end{equation}
The coupling $g_{05}$ is $g_0$ of the Letter. Taking $b_5=1/e_5$ gives the coefficients $g_0^2/2$ for each squared electric field and $10/g_0^2$ for the plaquette potential.

For the subgroup we want three independent magnetic coefficients. Writing the plaquette product in block form, we split the six-dimensional trace potential into
\[
\begin{aligned}
 V(U)&=1-\tfrac16\operatorname{Re}(\operatorname{tr}U+\det U_{(2)}),\\
 V_j(U)&=(j^2-|\operatorname{tr}U_{(j)}|^2)/(12j),\quad j=2,3,\\
 V_Y(U)&=V(U)-V_2(U)-V_3(U).
\end{aligned}
\]
We take $V_G(U)=\sum_{f=Y,2,3} b_f V_f(U)$ with $b_f>0$. Section~\ref{sec:sm} derives the squared lengths $m_f$ and shows that the three potentials are nonnegative and separate the factors to quadratic order. In either theory the bare wave speed for factor $f$ is $\sqrt{e_fb_f}$.

\paragraph{Coupling the matter to the links.}
To contract fields at different sites we transport them to a common site. The bound $M$ on the interaction range and path lengths [Eq.~\eqref{eq:scales-hop}] makes each displacement unambiguous for $n>2M$. In each straight hop involving $\mathrm L$ we insert the ordered link product in its representation. In every other term we transport all fields, including the pairing field, to the center $j$ of the interaction in their respective representations. We use shortest paths with a common ordering of the axes for all fields in a term, then average over the six orderings. Each fermion crossing of a periodic boundary contributes a minus sign.

Transport cancels the rotations at the displaced endpoints. All fields in the contraction now rotate together at $j$, so global invariance of the ungauged interaction gives
\[
 \mathcal D_A[\rho(kU)]=D(\rho k)\mathcal D_A[\rho U]D(\rho k)^\dagger .
\]

\paragraph{Unitarity and reflection positivity.}
Unitary evolution requires a self-adjoint Hamiltonian that preserves Gauss's law.\footnote{For the nonlocal Hamiltonian of Quinn and Weinstein see Ref.~\cite{QuinnWeinstein}. For boundary Hamiltonians see Refs.~\cite{SenDisk,Grabowska}, for extensions of gauge fields into the bulk Refs.~\cite{DiskFlow,SlabFlow} and for a gauge-fixing approach Ref.~\cite{Bock}.} For the proof of principle the electric energy is nonnegative and elliptic on the compact product of link groups. Its self-adjoint domain consists of matter-valued functions with square-integrable weak derivatives through order two. Compactness of the link manifold and finite matter dimension give compact resolvent. Adding the bounded Hermitian plaquette and matter terms preserves the domain, self-adjointness and compactness of the resolvent. Thus the energy is bounded below and each bounded interval contains only finitely many levels counted with multiplicity. For the untruncated rotors in the practical $\mathrm{SU}(5)$ theory, compactness of the resolvent on physical states uses Gauss's law (Sec.~\ref{sec:practical-locality}).

The Laplacians are invariant under rotations at either end of a link, and the plaquette energies are invariant under conjugation. Together with matter covariance this makes the Gauss projection commute with the Hamiltonian and its resolvent. The physical restriction is self-adjoint and generates unitary evolution. A symmetry at fixed links alone would not suffice.\footnote{For chiral charges and anomalies see Refs.~\cite{StagCharge,StagH,StagABJ,StagFull,StagNonsinglet,WilsonCharge,AxialHilbert,GioiaT,OnsagerKT,AnomCPT}. For Weyl and boundary modes see Refs.~\cite{Misumi,StagEdge,StagWall}. For a locality obstruction and a route to local gauging see Refs.~\cite{FX,Su}, respectively.} The spatial overlap axial charge~\cite{MatsuiCanonical,ImprovedGW}, for example, need not commute with the electric energy~\cite{HOverlap,HayataChiral}.

In the Euclidean formulation reflection positivity enters the reconstruction of a Hamiltonian~\cite{OS,LusTM,OSLat}. For Wilson mass parameter $0<m\le1$ in lattice units, Kikukawa and Usui~\cite{KU} prove link reflection positivity for the free overlap Dirac fermion and a restricted set of Weyl observables. On the full field algebra of a free overlap Weyl fermion on the infinite four-dimensional lattice, Lu and Shao~\cite{Lu} exclude a translation-covariant time reflection acting antilinearly on the span of elementary fields with exponentially decaying kernels. The unpublished interacting examples~\cite{NC} also concern finite lattice spacing. Neither result rules out reflection positivity in the continuum limit.\footnote{For other prescriptions for the chiral determinant and comparisons at finite volume see Refs.~\cite{Hsu,Wit26,Liu,MisumiAPS}.} Here reflection positivity follows directly from evolution on the physical Hilbert space. For Euclidean times $t_i\ge0$ and physical vectors $\psi_i$,
\[
 \sum_{i,j}\langle\psi_i,e^{-(t_i+t_j)H}\psi_j\rangle
 =\left\|\sum_j e^{-t_jH}\psi_j\right\|^2\ge0 .
\]
For a string of bounded physical operators at positive times, write later times on the left. Reflection reverses the order and takes the adjoint of each operator, so pairing the strings gives the Gram matrix of the states they prepare from the vacuum. In particular a physical operator paired with its adjoint has nonnegative spectral weights given by the squared magnitudes of its transition matrix elements. This reflection requires no microscopic time-reversal symmetry and imposes no pointwise sign condition on a fermion determinant for a prescribed history of the gauge and pairing fields.

\subsection{Common parameters and energy scales}\label{sec:compact-b}

We choose the lattice spacing so that the lowest three-fermion states fit below the mirror threshold even on the coarsest lattice. In bounding this threshold we measure energies from the physical ground state (Sec.~\ref{sec:patch}). In comparing ordered levels we keep the ground energy itself, with the subtractions in Eq.~\eqref{eq:compact-H} (Sec.~\ref{sec:band}).

\paragraph{Refining the lattice.}
At fixed box length $L$, ten halvings of $a$ take us from $n_b=2M+4$ sites per side to $1024n_b$. We hold the matter Hamiltonian fixed in lattice units, including the factor $\delta$ multiplying the mirror and auxiliary energies. Thus $\gamma=aE_{\rm mir}$ stays fixed [Eq.~\eqref{eq:band-threshold}] while the predicted mirror threshold in box units, $n\gamma$, doubles at each step.

The lowest antiperiodic momentum has magnitude $\sqrt3\pi/L$. Thus the free energy of three such fermions is $3\sqrt3\pi\simeq16.324$ in box units, just below $n_b\gamma\simeq16.579$. After the first halving we can also include the second particle--hole line of the spatially uniform current, at $2\sqrt{11}\pi$ from momenta such as $(3,1,1)\pi/L$ (Sec.~\ref{sec:gs-physical}). We take the upper edge of the comparison window to be
\begin{equation}
  W=\begin{cases}16.34 & n=n_b,\\
                 21.5  & n\ge2n_b.
     \end{cases}
  \label{eq:compact-hierarchy}
\end{equation}
The comparison Hamiltonian retains fermion momenta through $P/L$ with $P=46$. This leaves room for momentum shifts by constant gauge potentials. Section~\ref{sec:band} bounds the cost of leaving the retained space and controls the energy subtractions.

\paragraph{Gauge couplings.}
The eleven lattices test the spectrum as we vary the cutoff at fixed volume. We prescribe the one-loop running of the target theory without a Higgs field as an input to this test. At the reference spacing $L/n_b$ we take $g_{0f}=x\rho_f$ with a common scale $x>0$. The table gives the squared generator lengths $m_f$, ratios $\rho_f$ and one-loop coefficients $B_f$ for the inverse squared couplings~\cite{GrossWilczek,Politzer}. For adjoint Casimir $C_A$ and total Weyl index $T_f$ these satisfy $24\pi^2 B_f=11C_A-2T_f$. In $\mathrm{SU}(5)$ each generation contributes $3/2+1/2$ to $T_5$, giving $55-12=43$. Section~\ref{sec:sm-a} gives the subgroup count.
\begin{center}
\begin{tabular}{ccccc}
\hline\hline
$f$ & $5$ & $Y$ & $2$ & $3$\\ \hline
$m_f$ & $1/10$ & $11/36$ & $1/12$ & $1/12$\\
$\rho_f$ & $0.52$ & $0.44$ & $0.52$ & $0.53$\\
$24\pi^2 B_f$ & $43$ & $-20$ & $10$ & $21$\\ \hline\hline
\end{tabular}
\end{center}
Writing $v_f$ for the ratio of each squared coupling to its reference value, we take
\begin{align}
 g_{0f}^{-2}&=(x\rho_f)^{-2}+B_f\log(n/n_b),\nonumber\\
 e_f&=m_f g_{0f}^2,\qquad b_f=e_f^{-1},\qquad
 v_f=g_{0f}^2/(x\rho_f)^2.
 \label{eq:compact-tune}
\end{align}
Thus $v_f=1$ at $n_b$ and all bare gauge-wave speeds are one throughout.

With $x=(25/13)10^{-424}$ the $\mathrm{SU}(5)$ coupling starts at $10^{-424}$ and decreases on refinement. At each such coupling the two-sided bound on the $\mathrm{SU}(5)$ mirror threshold holds for every even $n>2M$. For the subgroup we establish mirror exclusion on the sequence itself. Section~\ref{sec:scales} checks the bounds for both groups.

\paragraph{More economical realizations.}
The large numbers of sites reflect a trade-off in the proof. Reducing $\delta$ slows the auxiliary excitations but lowers the mirror gap in lattice units by the same factor. Keeping the three-fermion states below the gap then requires more sites per side, making it harder to control gauge fluctuations throughout the box.

In a related construction at identity links, the lowest three-fermion energy on a $28^3$ lattice with antiperiodic fermions is $3\sqrt3\pi/(28a)$, below the paired-sector gap reported in work in progress~\cite{NC2}. In Sec.~\ref{sec:practical} we make a different choice to study dynamical gauge fields on small lattices.

\SupplementSection{Construction and stability of the finite matter interaction}{sec:matter}

Our task at identity links is to gap the mirrors without breaking $\mathrm{SU}(5)$ or giving $\mathrm L$ a mass.\footnote{See Refs.~\cite{Swift,Montvay} for early scalar and mirror models, Refs.~\cite{CTRX,NeubCTRX} for a proposed lattice Standard Model and its critique, and Refs.~\cite{Waveguide,WaveguideStrong} for extra light states at waveguide boundaries.} We first pair the mirrors at fixed $X$, then arrange for the fermions to change partners as the field fluctuates. We work with one generation in units of $1/a$ before energy subtraction. Section~\ref{sec:matter-e} assembles the finite-range interaction and gauges it.

Opening a gap by interactions that preserve a symmetry forbidding a bilinear mass is called symmetric mass generation~\cite{FK,WangYou}.\footnote{For studies in one spatial dimension see Refs.~\cite{WangWen1D,DeMarcoWen,Zeng,StagCancel,Zakharov,VillainFerm,ChiPump} and for end modes of a Majorana chain Ref.~\cite{Araki}. See also Refs.~\cite{VillainGauge,LootensS} for chiral gauge Hamiltonians in one spatial dimension and Refs.~\cite{KDAnom,KDLattice} for K\"ahler--Dirac fermions in four spacetime dimensions.} Four-dimensional studies include staggered fermions~\cite{Ayyar,CS,Stagger,ButtHiggs,SMGGuide,ButtSMG}, interacting boundary modes~\cite{YBX,YouXu,WW} and confined composites~\cite{RazamatTong,TongSMG}.

To measure the mirror gap we must separate it from excitations of $\mathrm L$, which can cost arbitrarily little in a large box. During the proof we give $\mathrm L$ a mass by coupling it to a reflected copy with opposite chirality (Sec.~\ref{sec:matter-c}). This auxiliary copy contributes no modes to the physical lattice. We construct the mirror interaction densities $h_j$ on a test torus of side $m=5\times10^{26}$. This is just larger than the bound $4.9\times10^{26}$ on the diameter of each support in the maximum norm. We treat the longer straight hops involving $\mathrm L$ separately. Section~\ref{sec:matter-f} explains the passage to physical volumes and the removal of the extra copy at flat links.

\subsection{One copy and its symmetries}\label{sec:matter-a}

A bilinear in $\mathrm R$ alone cannot give it an $\mathrm{SU}(5)$-invariant mass. The two-component fields $\mathrm L,\mathrm R$ carry
$\mathcal R=\wedge^2\mathbf5\oplus\wedge^4\mathbf5
=\mathbf{10}\oplus\overline{\mathbf5}$~\cite{GG74,BaezHuerta},
with $\wedge^r$ the antisymmetric tensor power. To give $\mathrm R$ a Dirac mass we add a spinor $\mathrm L'$. A second spinor $\mathrm R'$ lifts its doublers. Both carry $\mathcal R'=\wedge^{\rm even}\mathbf5=\mathbf1\oplus\mathcal R$. The singlet completes the sixteen flavors that pair in $\mathrm R'$ (Sec.~\ref{sec:matter-c}).

\paragraph{The two lattices.}
The orientations $X_j\in S^9\subset\mathbb C^5$ of the pairing field at neighboring coarse sites can be antipodal. To interpolate gradually at fixed pairing strength, we put both auxiliary spinors on a grid of spacing $a/K$.\footnote{For interpolation onto a finer fermion lattice see Refs.~\cite{HernandezSundrum} (gauge fields) and~\cite{HernandezBoucaud}, Eqs.~(9) and (10) (a compact scalar in two dimensions).} With $K=19$ each site $j$ has $K^3$ fine positions $j+u/K$, $u_i=-9,\ldots,9$, sharing its gauge rotation. Both grids have antiperiodic fermions along all three axes.

\paragraph{The quantum rotor.}
Initially each rotor has a constant wave function with respect to the uniform probability measure on $S^9$.\footnote{See Wen~\cite{Wen}, Eq.~(2), for the ten-component mass and Kikukawa~\cite{Kik16}, Sec.~4.5, for $S^9$ spins in a Euclidean overlap measure. For a fixed-length Higgs field with a Majorana coupling on one wall see Ref.~\cite{AokiMajorana} and for a quantum rotor in the bulk used to gap a mirror boundary see Ref.~\cite{YouXu}, Eqs.~(20)--(22).} We retain polynomials through degree $q_b=10^{124}$ in the ten real coordinates. Section~\ref{sec:matter-d} bounds this truncation error.

For the finite approximation we embed the rotor in a larger space. Only the first column of the frame below enters the pairing field. We keep the orthogonal complement of the rotor states above the band of interest. To specify the full site Hilbert space, complete $X_j$ to an orthonormal frame in $\mathbb R^{10}$ and adjoin a coordinate in $[0,1]$. The \emph{orientation register} consists of all polynomials of total degree at most $q_b$ in the frame entries and this coordinate, with normalized Haar and uniform measures on $O(10)$ and $[0,1]$, respectively. The first column $X_j$ is then uniform on $S^9$. Polynomials in this column alone form the \emph{active} subspace. Gauge rotations multiply the frame on the left in the real ten-dimensional representation.

Initially every register state orthogonal to the constant costs $\delta=62204\times10^{-48}$, including the entire inactive complement. All have even fermion parity. Vacuum transport acts within the active space, and the final Hamiltonian preserves the active and inactive sectors separately at each site (Sec.~\ref{sec:matter-e}). We call the active or inactive status of a register its \emph{flag}. Through $0.995E_{\rm mir}$ all registers are active even before the change of basis excluding mirrors (Sec.~\ref{sec:patch-e}).

Counting spin, species and flavor gives $60$ coarse fermion modes and $64$ per fine position per generation. With register dimension $d_{\rm reg}(q_b)$ the site matter dimension is $[2^{60+64K^3}d_{\rm reg}(q_b)]^3$.

\paragraph{Symmetries.}
To restore exact symmetries after truncation we average over the compact group $\mathcal G$ generated by global $\mathrm{SU}(5)$, proper cubic rotations including spin, time reversal $\mathcal T_{\rm rev}$ and a second antiunitary $\Theta$ exchanging particles and holes. Write $a^\dagger(v)$ for creation, linear in the wave function $v$, and $a(v)$ for its adjoint. With Pauli matrices $\sigma_i$ and inversion $\mathcal I$ of sites and offsets,
\[
\begin{aligned}
 \mathcal T_{\rm rev} a^\dagger(v)\mathcal T_{\rm rev}^{-1}&=a^\dagger(i\sigma_2\bar v),\\
 \Theta a^\dagger(v)\Theta^{-1}&=is\,a(\mathcal I v),
\end{aligned}
\]
where $s=+1$ on $\mathrm L,\mathrm L'$ and $-1$ on $\mathrm R,\mathrm R'$. Both conjugate bosonic wave functions. In addition $\mathcal T_{\rm rev}$ left-multiplies frames by complex conjugation viewed as a real matrix, and $\Theta$ inverts register positions. On the reflected copy we reverse the sign of $s$ by composing $\Theta$ with fermion parity. This compensates the minus sign from reordering the two fields in the mass coupling between copies. Translation invariance follows by summing translates of a single density. Since $\mathcal T_{\rm rev}^2$ is fermion parity, a unique time-reversal-invariant vacuum is even. The operation $\Theta$ conjugates color multiplets and relates opposite constant gauge potentials (Sec.~\ref{sec:spin}).

\subsection{Finite-range hopping of the light field}\label{sec:matter-b}

We want a left-handed fermion of speed one near zero momentum and a Wilson mass~\cite{Wilson77} lifting both chiralities at the seven other kinetic zeros. At identity links the physical finite-range blocks involving $\mathrm L$ act on $e^{ik\cdot j}$ of momentum $k/a$ by
\begin{equation}
 \begin{aligned}
 h_{\mathrm{LL}}(k)&=-\sum_i\sigma_i F_{\rm kin}(k_i),\\
 h_{\mathrm{LR}}(k)&=h_{\mathrm{RL}}(k)=d(k)I,\qquad
 d(k)=\sum_i d_1(k_i).
 \end{aligned}\label{eq:mat-hop}
\end{equation}
Here $I$ is the spin and flavor identity. All other terms, including the $\mathrm R$ kinetic energy, lie in densities $h_j$ of maximum-norm radius $r_H=245\times10^{24}$.

Exactly linear dispersion and zero mixing on an open ball require hopping of unbounded range. For finite range we match $F_{\rm kin}(t)=t$, $d_1(t)=0$ through order $R=10^{24}$ at zero with trigonometric polynomials of degree $\le M\simeq8.34432\times10^{44}$ [Eq.~\eqref{eq:scales-hop}]. The range bound $M$ greatly exceeds the side $m$ of the test torus. There we sum all hops to each endpoint with antiperiodic winding signs. Physical sides $n>2M$ allow unambiguous straight paths.

\paragraph{Smooth dispersion and mixing.}
First separate momentum regions with a smooth cutoff equal to one through $r_1$ and zero from $r_2$ on, $0<r_1<r_2$. For $E(t)=e^{-1/t}$ at $t>0$ and zero otherwise, set
\[
 S(t)=\frac{E(t)}{E(t)+E(1-t)},\,
 \chi_{r_1,r_2}(k)=1-S\left(\frac{|k|^2-r_1^2}{r_2^2-r_1^2}\right).
\]
On $[-\pi,\pi]$ set $P_0(t)=S(10(|t|-1.25))$. Define the unscaled kinetic term $f$ and mixing $d_s$ by $f(0)=d_s(0)=0$ and
\[
 f'=1-P_0^2/\langle P_0^2\rangle,\qquad
 d_s'=\tfrac14 P_0^2\sin t ,
\]
with brackets denoting period average. The even, zero-mean $f'$ makes $f$ odd and periodic. For $|t|\le1.25$, $f(t)=t$ and $d_s(t)=0$. Outside this interval we need a lower bound on the energy $\sqrt{f^2+d_s^2}$. Since $\langle P_0^2\rangle\ge1-1.35/\pi$, $f'\ge-0.754$, giving $|f|\ge0.68$ for $1.25\le|t|\le2$ and $|f|>0.225$ for $2\le|t|\le2.35$. For $|t|\ge2.35$, $d_s\ge(\cos1.35-\cos2.35)/4>0.225$.

To slow auxiliary propagation we multiply the terms independent of $\mathrm L$ by $\delta$. Scaling the Wilson mixing by $(1+\delta)/2$ preserves the smooth vacuum. Above $|k|=1.2$ this choice gives a sum of commuting matrices that preserves the signs of the coarse energy eigenvalues (Sec.~\ref{sec:matter-e}). The physical hopping functions $F_{\rm kin},d_1$ approximate the rescaled smooth functions $f,(1+\delta)d_s/2$.

\paragraph{Replacing the smooth functions by finite hopping.}
We need unit speed at the origin, a bound on the group velocity throughout the zone and negligible mixing of the light modes with the mirrors at small momentum. A sharp Fourier truncation need not preserve the speed bound $(F_{\rm kin}')^2+3(d_1')^2\le1$ of Sec.~\ref{sec:prop}. In particular the kinetic term already saturates the bound at zero momentum. We leave room for the mixing wherever it is nonzero by replacing $P_0^2$ in the two derivatives by ordered polynomials $p\ge\theta\ge0$.

We convolve $P_0$ with a kernel whose Chebyshev factor suppresses distant samples and whose Dirichlet factor preserves low frequencies to high accuracy. With $T_j(\cos t)=\cos jt$ set
\[
 L_*(t)=T_{0.49M}(1.4\cos t+0.4)/T_{0.49M}(1.8).
\]
Multiply $L_*$ by the Dirichlet kernel $\sum_{|j|\le0.008M}e^{ijt}$ and normalize to unit mean. All cutoffs are integral since $10^{21}$ divides $M$.

To specify the hopping coefficients by finite arithmetic, average $P_0(t)\cos jt$ at $M^3$ equally spaced points starting at $-\pi$, doubling the result for $j>0$. Use $M^2$ terms per arctangent in Machin's formula $16\arctan(1/5)-4\arctan(1/239)$, degree-$M^2$ Taylor polynomials at zero for cosine and exponential without angle reduction, and $E(t)=0$ below $1/(10M)$. Apply the exact kernel multipliers and round down to multiples of $4^{-M}$. Fix degree $0.498M$ for the result $H_c$ by replacing a zero top coefficient by $4^{-M}$.

Subtract the Taylor polynomial in a periodic coordinate to match $P_0$ through order $R$ at zero,
\[
 h(t)=H_c(t)-\left[\operatorname{Taylor}_{v=0}^{R}
                          H_c(\arcsin v)\right]_{v=\sin t}.
\]

To suppress mixing more strongly near zero we use two binomial tails $W_j$ with different thresholds. A positive correction $Q_*$ ensures $F_{\rm kin}'<1$ off the origin. For $t_*=2\arctan(0.716)$ define
\[
\begin{aligned}
 Q_*(0)&=2^{-\lceil1.64 M\rceil},\\
 Q_*'(t)&=2^{-\lceil M^{0.496}\rceil}\sin t
 \sum_{\pm} L_*(t\pm t_*)^2,\\
 W_j(t)&=\Pr\{\mathrm{Bin}(0.003M,\sin^2(t/2))\ge j\},\\
 p(t)&=W_{10^{-21}M}(t)\,[h(t)^2+Q_*(t)],\\
 \theta(t)&=W_{10^{-6}M}(t)\,h(t)^2 .
\end{aligned}
\]
Set $F_{\rm kin}(0)=d_1(0)=0$ and
\begin{equation}
 F_{\rm kin}'=1-p/\langle p\rangle,\qquad
 d_1'=\frac{1+\delta}{8}\theta\sin t .
 \label{eq:mat-final}
\end{equation}
Here $Q_*$ is even and increasing on $[0,\pi]$. The degrees of $h,Q_*,W_j$ are $0.498M$, at most $0.98M+1$, and $0.003M$, respectively. The tail for $b$ trials has leading coefficient $(-1)^{b-j}\binom{b-1}{j-1}$ in the success probability. Both derivatives have zero mean and degree $\le0.999M+1<M$, with equality in the degree bound for $d_1'$. Since $W_j$ vanishes to order $2j$ and $2\cdot10^{-21}M>R$, both errors vanish through order $R$. Integration gives rational sine and cosine coefficients since $\sin t_*,\cos t_*$ are rational.

\paragraph{Accuracy in momentum and position space.}
Taylor matching fixes the derivatives at the origin. We also need a bound on the mixing throughout a small ball, where it must be negligible compared with the mirror gap. In position space we control the sum of many long hops by a weighted Fourier norm. Both estimates use the smoothness of the original cutoff. Write $\widehat g(j)=\langle ge^{-ijt}\rangle$. For $g=P_0,f,d_s$, integrating by parts $\lfloor\sqrt{|j|/10^8}\rfloor$ times gives $|\widehat g(j)|\le10e^{-\sqrt{|j|/10^8}}$. Here we use, for integers $u\ge1$,
\[
 \sup_t\sum_{i=0}^{u}\frac{|g^{(i)}(t)|}{i!}
                  (5\cdot10^6u)^{-i}\le3 .
\]
For $t>0$, Cauchy's estimate at radius $t/2$, where $\operatorname{Re}(1/z)\ge2/(3t)$, bounds $|E^{(i)}(t)|/i!$ by $(10u)^i$ for $i\le u$. Along each axis we allow a quadratic argument of $S$ with linear and quadratic coefficients bounded by $308,14000$. At radius $(5\cdot10^6u)^{-1}$ the absolute sum of positive orders in either exponential is below $0.001$. The real denominator exceeds $0.1$, so a geometric series controls its reciprocal. Integration gives the result for $f,d_s$ since $|f|\le1.35$, $|d_s|\le1/2$. For cutoffs on the momentum torus we integrate along the axis with $|j_i|=|j|_\infty$.

To estimate the multipliers we expand $T_{0.49M}(z+0.4(z+1))$ about $z=\cos t$. The Fourier coefficients are nonnegative since $T_j'(\cos t)=j\sin(jt)/\sin t$ is a nonnegative sum of cosine modes. Those of $L_*$ sum to one. For $0\le y\le10^{-3}$ the hyperbolic cosine formula gives $L_*(iy)\le2e^{10My^2}$. At $y=10^{-4}$ the mass beyond $0.004M$ is at most $2e^{-0.004My}L_*(iy)<e^{-10^{-7}M}$. Summing in the Dirichlet window, the normalized multiplier differs from one by at most $3e^{-10^{-7}M}$ below $0.004M$ and is at most $1.01$ everywhere.

Grid sampling adds aliases beyond $M^3/2$, contributing less than $e^{-2M}$. The Machin error is at most $20\cdot5^{-2M^2}$ and Taylor remainders at most $e^{10M}(10e/M)^{M^2}$ for arguments up to $10M$ in modulus. Clipping $E$ costs at most $e^{-10M}$. Since $E'$ is bounded and the denominator exceeds $0.1$, evaluation errors are below $e^{-8M}$ per coefficient. Including rounding and the forced top coefficient, $H_c$ differs from exact convolution by less than $e^{-1.3M}$ in absolute Fourier sum. Since $\langle P_0\rangle\le1-1.25/\pi$ and monotonicity on $[0,\pi]$ bounds other cosine coefficients by $2/(\pi j)$, rounded coefficients have modulus below $.7$ and fit in $2M+1$ signed bits.

Beyond angular distance $1.14$ the Chebyshev numerator has modulus at most one. Since $\cosh(1.19)<1.8$ the kernel there is bounded by $e^{-0.58M}$. For $|t|\le0.101$ only this tail samples $P_0$ and its derivatives. Up to $R$ derivatives amplify the convolution bound by at most $3(5\cdot10^6R^2)^R$ and coefficient errors by $M^R$. Thus $|H_c^{(i)}|\le e^{-0.579M}$ on this arc for $0\le i\le R$. The series of $\arcsin v$ has absolute coefficient sum $\pi/2$ and $\sin t$ has absolute Fourier sum one, so the Taylor correction has absolute Fourier sum at most $e^2e^{-0.579M}$.

Since $t_*>1.241$, both shifted arguments in $Q_*'$ stay beyond $1.14$ on this arc. The squared kernel and $1.64\log2>1.1366$ give $Q_*\le e^{-1.136M}$. Outside the arc the binomial mean exceeds $7.6\cdot10^{-6}M$. For $N$ successes, Markov's inequality on $e^{-N}$ gives $1-W_j\le e^{-10^{-7}M}$ for both thresholds.

To control products use the submultiplicative norm
\[
 \mathcal F_\alpha(g)=\sum_j|\widehat g(j)|e^{\alpha\sqrt{|j|}},
 \qquad \alpha=1/\sqrt{10^9}.
\]
Summing $10e^{-0.000068\sqrt{|j|}}$ gives $\mathcal F_\alpha(P_0)<10^{12}$. Above frequency $0.004M$ the decay exponent exceeds $4.29\cdot10^{-6}\sqrt M$. Including low-frequency multiplier errors, rounding and Taylor subtraction gives $\mathcal F_\alpha(h-P_0)\le e^{-2\cdot10^{-6}\sqrt M}$.

For $Q_*$ we use $y=M^{-1/3}$ and $2\sqrt{|j|}\le y^{-1}+y|j|$. Each shifted $L_*$ has absolute Fourier sum with weight $e^{y|j|}$ at most $2L_*(iy)$. Applying this to $Q_*'$ and integrating gives $\mathcal F_\alpha(Q_*)\le10^3e^{25M^{1/3}}2^{-M^{0.496}}\le e^{-0.6M^{0.496}}$.

The two arc estimates bound $(1-W_j)h^2$ and $(1-W_j)(h^2+Q_*)$ by $3e^{-10^{-7}M}$. The degree bound lets us pass to $\mathcal F_\alpha$ at cost at most $(2M+1)e^{2\sqrt M}$. Consequently $\mathcal F_\alpha(p-P_0^2)+\mathcal F_\alpha(\theta-P_0^2) \le e^{-1.9\cdot10^{-6}\sqrt M}.$ The means of $p,P_0^2$ exceed $0.56$, so normalization costs at most $2+4\mathcal F_\alpha(P_0)^2$ times the error in $p$. Integration from zero costs at most a factor two.

For $u=F_{\rm kin}-f$ or $u=d_1-(1+\delta)d_s/2$ we obtain $\mathcal F_\alpha(u)\le e^{-1.8\cdot10^{-6}\sqrt M}<e^{-5\cdot10^{16}}.$ On $|t|\le0.101$ the small-arc estimates and integration give $|u|,|F_{\rm kin}'-1|\le e^{-1.13M}$. Since $0\le\theta\le p\le1.003$ and $c=1/\langle p\rangle\in[0.99,1.755]$, Eq.~\eqref{eq:mat-final} gives
\[
 (F_{\rm kin}')^2+3(d_1')^2\le 1+p[(c^2+3/16)p-2c]\le1
\]
by convexity and checking both endpoints in $c$.

\paragraph{Zeros of the kinetic term.}
To exclude new zeros use $|u|,|u'|<10^{-3}$ from the weighted bound. Thus $F_{\rm kin}$ increases on $[0,1.25]$, stays positive through $2$, then decreases on $[2,\pi]$ since $\langle P_0^2\rangle\le1-1.25/\pi$. By oddness and periodicity its only zeros are $0,\pi$. At all seven zeros with a $\pi$ component the mixing is positive since $d_1(0)=0$ and $d_s(\pi)>0.225$.

\subsection{The mirror gap at fixed field}\label{sec:matter-c}

The Wilson mass leaves $\mathrm R$ light near zero momentum. We give it a Dirac mass and isolate the modes sensitive to the pairing field. We will show that the modes affected by $X$ cost more than $.164$ for every interpolated configuration. This uniform bound lets us follow the vacuum as $X$ fluctuates (Sec.~\ref{sec:matter-d}).

We estimate the gap of the \emph{unscaled smooth} matrix on the test torus at identity links. In Eq.~\eqref{eq:mat-hop} this means using $f,d_s$ in place of $F_{\rm kin},d_1$ and setting $h_{\rm RR}=-h_{\rm LL}$. Section~\ref{sec:matter-e} uses the rescaled smooth matrix $\mathcal A^\delta$ to compare with the physical finite-range interaction.

\paragraph{Mixing the coarse and fine fields.}
Near zero momentum $\mathrm L'$ gives $\mathrm R$ its mass. At the fine-lattice doublers $\mathrm L'$ mixes with $\mathrm R'$. Denote fine momentum in units of $K/a$ by $l$ (the symbol $\ell$ labels a link). Thus $Kl=k$ modulo $2\pi$ in each component. At coarse momentum $k$ the $\mathrm R$--$\mathrm L'$ mixing selects the charged fine wave at $l=k/K$ with offset coefficients $K^{-3/2}e^{il\cdot u}$ and amplitude $b(k)=b_0\chi_{.72,1.2}(k)$, $b_0=.218$. For $(\mathrm L',\mathrm R')$ use the unitary part of a Wilson kernel, as in Ref.~\cite{Neub0}. Set
\[
\begin{aligned}
 D_w&=\sum_i e^{il_i\sigma_i}-2I,\quad
 U_w=D_w/|D_w|=cI+2is_{\rm w},\\
 p_w&=\sqrt{(1-c)/2},\quad z=1-\chi_{.34,.90}(l),\\
 s_*&=s_{\rm w}+\chi_{.18,.34}(l)(3.61\boldsymbol\sigma\cdot l-s_{\rm w}),\\
 h_{\rm fine}&=
 \begin{pmatrix}-s_*&zp_w^2\\zp_w^2&s_{\rm w}\end{pmatrix}.
\end{aligned}
\]
Here $c$ is real, $s_{\rm w}$ Hermitian and $G=|D_w|=(D_w^\dagger D_w)^{1/2}$ scalar with $G^2=1+2\sum_{i<j}(1-\cos l_i)(1-\cos l_j)$, so $1\le G\le5$. The mixing $zp_w^2$ equals one at each doubler and vanishes for $|l|\le.34$. Where $b\ne0$, $|l|\le1.2/K<.18$ gives diagonal entries $\boldsymbol\sigma\cdot k,-v\boldsymbol\sigma\cdot k$ for $(\mathrm R,\mathrm L')$, $v=3.61/K=.19$.

\paragraph{Spin and flavor of the pairs.}
The $\mathrm L'$ singlet has no partner in $\mathrm R$. Give it a Majorana mass by pairing $l,-l$ with creation matrix $b_0J\chi_{.1,.2}(l)$, $J=i\sigma_2$. For $\mathrm R'$ use the ten-component coupling of Refs.~\cite{Wen,BenTovZee,Kik16}. At fine site $y$ the creation matrix is $J\otimes\mathcal N(X)$, with $X=X(y)$ obtained by interpolation. There is no additional rotor at $y$. With $\psi\chi=\sum_{\alpha\beta}J_{\alpha\beta}\chi_\beta\psi_\alpha$ symmetric by anticommutation, the annihilation terms (in adjoint order) defining $\overline{\mathcal N}$ are
\[
 s'F'_a X^a -{T'}^{ab}F'_a X_b^*
 -\tfrac18\epsilon_{abcde}{T'}^{ab}{T'}^{cd}X^e .
\]
Here $s',T',F'$ are the $\mathbf1,\mathbf{10},\overline{\mathbf5}$ of $\mathrm R'$, with $\epsilon_{12345}=1$. At $X=\mathbf e_5$ this gives
\[
 s'F'_5-\sum_{a=1}^4{T'}^{a5}F'_a
 -{T'}^{12}{T'}^{34}+{T'}^{13}{T'}^{24}-{T'}^{14}{T'}^{23}.
\]
Omitting $s'$ leaves $F'_5$ unpaired. Removing either charged multiplet leaves an unpaired $\mathbf4$ or $\overline{\mathbf4}$ of the stabilizer $\mathrm{SU}(4)$.

The eight pairs make $\mathcal N(\mathbf e_5)$ symmetric and unitary. Since $\mathcal N(gX)=\mathcal R'(g)\mathcal N(X)\mathcal R'(g)^T$ for $g\in\mathrm{SU}(5)$, transitivity on $S^9$ gives equal pairing strength for every orientation. Real linearity then gives $\mathcal N(Y)^\dagger\mathcal N(Y)=|Y|^2 I$ even for differences $Y=X-X'$.

\paragraph{Quadratic Hamiltonian and changes of basis.}
To read off excitation energies combine the number term $h$ and pairing $\Delta$ in the particle--hole matrix $\mathcal A=\left(\begin{smallmatrix}h&\Delta\\\Delta^\dagger&-\bar h\end{smallmatrix}\right)$, $\Delta^T=-\Delta$. With $d\Gamma$ denoting second quantization, its traceless Fock lift is
\[
 \mathfrak q(\mathcal A)=d\Gamma(h)-\tfrac12\operatorname{tr}h+
 \tfrac12\sum_{ij}(a_i^\dagger\Delta_{ij}a_j^\dagger+\mathrm{h.c.}).
\]
Positive eigenvalues of $\mathcal A$ give quasiparticle energies. For uniform $X$ at $|l|\le.34$ the $\mathrm R'$ block squares to $I+s_{\rm w}^2$ since $s_{\rm w}(l)J=J\overline{s_{\rm w}(-l)}$.

We also lift generators of basis changes. Let $\mathcal C$ exchange particles and holes and conjugate coefficients. For $\mathcal C A^\dagger\mathcal C=-A$ write $\mathfrak b(u,\bar v)=a^\dagger(u)+a(v)$ and $\mathfrak q(A)=\tfrac12\sum_i\mathfrak b(Ae_i)\mathfrak b(e_i)^\dagger$ in any orthonormal doubled basis. Anticommutation gives $[\mathfrak q(A),\mathfrak b(w)]=\mathfrak b(Aw)$ and, using right singular vectors, $\|\mathfrak q(A)\|\le\operatorname{tr}|A|/2$. The lift thus preserves commutators since the difference commutes with every field and is traceless.

\paragraph{A temporary mass for the light fermions.}
To gap $\mathrm L$ during preparation we borrow the doubling idea of Refs.~\cite{Hastings07,Hastings17}. Here the second copy reverses the Pauli terms. The \emph{join} is a mass $\chi_{1/128,3/256}(k)/512$ that couples only the two light fields $\mathrm L$. It adds in quadrature to $|k|$ on its support.

For the comparison with finite hopping we also restore exact decoupling from the mirrors and linear kinetic energy near zero. We call this modification \emph{protection}. With $\chi=\chi_{3/64,1/16}(k)$ replace $F_{\rm kin}(k_i),d(k)$ by $(1-\chi)F_{\rm kin}(k_i)+\chi k_i,(1-\chi)d(k)$. Summing the cutoff bound of Sec.~\ref{sec:matter-b} over $24r^2+2$ sites per shell $r=|j|_\infty>0$ gives $\mathcal F_\alpha(\chi)<10^{32}$, using $\sqrt r$ in the weight. Each coefficient changes by at most $3\cdot10^{32}e^{-5\cdot10^{16}-\alpha\sqrt r}$ by convolution and $3e^{-1.13M}$ by the small-arc estimate. Their geometric mean is below $e^{-R-\sqrt{r/10^{11}}}$. Section~\ref{sec:matter-f} removes both modifications.

\paragraph{Modes independent of the pairing field.}
We return to the unscaled smooth matrix with the join and first bound the gaps unaffected by changes of $X$. For $|k|\le1.2$ the joined light gap is $\ge1/512$. Diagonalizing $(\mathrm R,\mathrm L')$ at fixed helicity gives a minimum cost $\sqrt{b^2+.595^2|k|^2}-.405|k|$, above $.20$ through $|k|=.02$ and always $\ge v|k|$ (Sec.~\ref{sec:patch-b}). Beyond $1.2$ the coarse gap exceeds $.225$ by Sec.~\ref{sec:matter-b}. Linear uncoupled charged $\mathrm L'$ modes cost $\ge1.2v$, linear singlets $\ge b_0$ by quadrature. For $.18\le r=|l|\le.34$ project $s_*$ along $l$. With $\chi_*=\chi_{.18,.34}(l)$ and $G^2\le1+r^4/6$,
\[
 |s_*|\ge r\left[3.61\chi_*+
 \frac{(1-\chi_*)(1-r^2/6)}{2(1+r^4/12)}\right]>.160197 .
\]
By monotonicity use left endpoints outside the brackets and right inside on 2100 equal intervals. Enclose cutoff values to $10^{-14}$ by halving exponential arguments into $[-1/2,1/2]$, bounding Taylor errors by twice the next term and squaring back.

\paragraph{Interpolation at fixed pairing strength.}
Linear interpolation can vanish between antipodal neighbors. We interpolate on $S^9$ in space and on simplices of dimension $\le3$ for vacuum transport and its phases. Edges turn the pairs, triangles compare the phases along different paths and tetrahedra enforce consistency (Sec.~\ref{sec:matter-d}). Ordinarily each simplex vertex carries a uniform orientation per copy except the last, which may carry independent $X_j$. In Sec.~\ref{sec:patch-c} two vertices may instead carry configurations before and after one switch, a simultaneous change of labels affecting at most one entry of each spatial set defined below.

We first select nested sets of sites, then assign them orientations making angles of at most $\pi/2$ with one another. Their average can never vanish. Take a unit cube with coarse sites at its corners. For $y$ relative to its center put $a_i=4|y_i|$, $a_*=\max a_i$. For $t$ uniform on $(0,1)$ fix coordinates with $a_i>t$ to the face toward $y_i$. Let $D$ contain the resulting vertices (none if no coordinate is fixed), adding the center if $t>a_*-1$. These sets are nested by inclusion. Rank $h$ is the face dimension, increased by one if the center is included. The center alone has rank zero. Thus $0\le h\le3$. At a corner or the center, $D$ contains just that point.

For each $D$ and simplex face $F$ list the constant reference orientations on $F$ and, for each rotor configuration on $F$, its labels on $D$. Each corner label denotes the orientation of its rotor. The center label denotes the arithmetic mean of the eight corner orientations without normalization to unit length. During the corner switches we retain the initial mean until the separate center switch. Count a shared label only once, even if it occurs at several simplex vertices. One rotor configuration contributes at most five labels. Across a switch only one label in $D$ can change, so both configurations together contribute at most six, leaving room for two references in a list of at most eight columns.

For each list take the point of its affine hull nearest zero and normalize it to obtain the \emph{pole}. If the nearest point is zero, as for an antipodal pair, project the coordinate vectors in $(\operatorname{Re}X,\operatorname{Im}X)$ order perpendicular to the span and normalize the first nonzero projection. Nested lists have nonobtuse poles. Indeed the larger list's nearest point is orthogonal to the difference of the two nearest points. A fallback pole is perpendicular to the smaller span, and two fallback projections are nested or orthogonal.

For barycentric weights $b_i$ set $F(u)=\{i:b_i>(1-u)/4\}$. For $D$ of rank $h$, normalize the mean pole of $(D,F(u))$ over $h/4<u<(h+1)/4$ to get $v_D$. Normalize the mean of $v_D$ over $t$ to obtain $X(y)$. Higher ranks sample larger simplex faces, so each mean combines at most four mutually nonobtuse unit vectors. Its squared norm is at least the sum of the squared weights, hence at least $1/4$. For fixed vertex data the interval lengths, hence $X(y)$, vary continuously with position and simplex weights. The interpolation agrees across faces since zero weights drop out and shared spatial faces exclude both centers.

As the vertex data vary, the pole can jump at a loss of rank. In the continuous vacuum and phase integrals with a fixed reference and independent uniform orientations for the remaining variables, these exceptional lists have measure zero. Indeed, subtracting the listed corners from eight times each center mean leaves sums over unlisted independent rotor variables, disjoint for the two centers if both occur. Thus each successive random column has probability zero of lying in the span of the preceding columns in $\mathbb R^{10}$. There are finitely many lists with at most eight columns apiece. The pole prescription therefore commutes with rotations almost everywhere. Neighborhoods of rank loss still matter for angular truncation (Sec.~\ref{sec:matter-d}). After sampling, the Haar average of the interaction over $\mathcal G$ enforces exact symmetry even if a sample uses a coordinate-dependent pole (Sec.~\ref{sec:matter-e}).

Along a spatial axis one interior threshold moves at speed four, giving slope at most $8\sqrt2$ after normalization. At breaks $b_i=b_j$ and $1-4b_i=h/4$ we differentiate toward the barycenter, breaking ties by successively smaller positive increments of independent coordinates in index order. A derivative moves at most two thresholds, each contributing at most $16\sqrt2$ before normalization. The two normalizations then give first and second derivative bounds $200,10^6$. On edges and triangles take moving weights $b_i\le1/4$ as independent coordinates (unit Jacobian). Each moves one threshold among at most two or three poles per rank. Since each rank weight is at most the norm of the final mean, first derivatives are bounded by $32$ or $16\sqrt6<40$. Outside the three corner squares of side $1/4$ at most one threshold moves, so pulled-back two-forms vanish.

\paragraph{Gap for a nonuniform pairing field.}
Only the block $\mathcal A_{\rm var}$ containing all $\mathrm R'$ modes and just those $\mathrm L'$ modes with $|l|>.34$ depends on $X(y)$. For uniform $X$ the mass commutes with $U_w$. For nonuniform $X$ the commutator measures how much the mass changes over the hops in $U_w$. To isolate this effect, rotate hole spins by $J$ on both input and output and then negate the hole rows. On $\mathrm L',\mathrm R'$ inputs $u,w$ (extend $u$ by zero) the outputs are $Y=-s_{\rm w}u+zp_w^2w,\ Z=zp_w^2u+s_{\rm w}w+Tw$, with $T$ the on-site skew unitary with upper and lower off-diagonal blocks $\mathcal N,-\mathcal N^\dagger$, respectively. We prove below that
\begin{equation}
 \|[U_w,T]\|\le1.442 .\label{eq:mat-polar}
\end{equation}
First bound the response on $\mathrm R'$ alone, where the pairing field enters. Set $A=s_{\rm w}/p_w$, $A^2=1-p_w^2$ (any Hermitian spin involution at zero), $\eta=(1-z^2)p_w^2$, $Q=1-\eta$. The normalized row $Q^{-1/2}(zp_w,A)$ eliminates $u$ from $(Y,Z)$, giving $Bw=Q^{-1/2}(p_w Q+AT)w$ with
\[
 \begin{aligned}
 B^\dagger B&=D+TA^2\eta Q^{-1}T^\dagger-p_w^2\eta,\\
 D&=(p_w-TA)(p_w-TA)^\dagger .
 \end{aligned}
\]
On the $\pm i$ eigenspaces of $T$ with projections $P_\pm$, $(p_w-TA)^\dagger$ acts by $p_w\pm iA$, both unitary. The overlap of the two images has norm $\|P_+U_wP_-\|\le\|[U_w,T]\|/2$ since $(p_w-iA)^2=-U_w$. Thus $\mathcal J=D-I$ is off diagonal with norm $\le a=.721$.

For $r=|l|\le.9$, $\sum(1-\cos l_i)\le b_r=r^2/2-r^4/74$ by the sixth-order cosine bound. Hence
\[
 p_w^2\le\tfrac12(1-(1-b_r)/\sqrt{1+2b_r^2/3}).
\]
Divide $[0,1]$ in $t=(r^2-.34^2)/.6944$ into 2500 equal intervals. Use right endpoints for $p_w^2$, left for $z=S(t)$, including the inner ball in the first interval. This gives $\eta\le.093872$, $p_w^2\eta\le.010996$, hence $B^\dagger B\ge(1-a-.010996)I>.5176^2 I$. Adding $\omega^2\|(u,w)\|^2$ to the squared output for real $\omega$ gives, with $P_{\mathrm R'}$ projecting onto the paired field,
\begin{equation}
 \|P_{\mathrm R'}(\mathcal A_{\rm var}-i\omega)^{-1}\|
 \le(.5176^2+\omega^2)^{-1/2}.\label{eq:mat-project}
\end{equation}

For the full gap retain the orthogonal row $Q^{-1/2}(-A,zp_w)$ contributing $\|\rho(u+\kappa Tw)\|^2$, with $\rho^2=p_w^2Q$, $\kappa=z/Q$ above $.34$ and zero otherwise. Reserve $.249^2\|w\|^2$ and complete the square in $Tw$ with $d=.5176^2-.249^2$ remaining. Thus $\mathcal A_{\rm var}^2\ge W^2$ with $W^2=.249^2$ on $w$ and $W^2=d\rho^2/(d+\kappa^2\rho^2)>.164^2$ on $u$. On intervals $[s,t]$ cut at $.34,.42,.55,.9$ use
$\rho^2\ge s^2(1-t^2/6)^2/[4(1+t^4/6)]$ from $s_{\rm w}^2$. Here $\kappa\le1$ since $(1+z)p_w^2\le1$, and $\kappa<.001$ on the first interval by the cutoff. Beyond $.9$ radial monotonicity of $\sum(1-\cos l_i)$ gives $\rho^2=p_w^2\ge.9^2/4-.9^4/48$, with $\kappa=1$.

\paragraph{Spatial variations of the pairing field.}
To bound Eq.~\eqref{eq:mat-polar} uniformly in the rotor orientations we need periodic upper bounds on the chords $d_{xy}=|X(x)-X(y)|$ across fine bonds. For $x,y$ in one closed coarse cube write
\[
 \begin{gathered}
 P=\sum_D p_Dv_D,\quad Q'=\sum_D q_Dv_D,\\
 X(x)=P/|P|,\quad X(y)=Q'/|Q'| .
 \end{gathered}
\]
All breaks in $t$ are multiples of $1/19$. Thus $p_D,q_D$ simply count occurrences of $D$ at the two endpoints among the midpoints of 19 equal intervals. Give identical sets a single index, adding repeated counts at each endpoint and filling missing counts with zero. Keep distinct sets separate even if their orientations coincide.

For a trial scale $\tau>0$ the arithmetic--geometric mean inequality gives a sufficient test for $X(x)\cdot X(y)\ge b\ge0$,
\[
 2P\cdot Q'-b(\tau|P|^2+|Q'|^2/\tau)\ge0 .
\]
Keep diagonal products one and minimize the other products separately over $[0,1]$ for nested sets and $[-1,1]$ otherwise. Since each endpoint uses a nested chain, two incomparable sets $a,d$ occur on opposite ends only. Their coefficient $2u=2(p_a q_d+p_d q_a)>0$ is independent of $b$.

When there is just one incomparable pair, sharpen the test by writing its term as $-2u+u|v_a+v_d|^2$. Let $-2H$ be the sum of all negative off-diagonal coefficients incident on $a$ or $d$, counting each unordered pair once. Each corresponding product lies between zero and $\min(1,|v_a+v_d|)$ since the third set is comparable with both. Completing the square therefore bounds these terms together with the incomparable pair below by $-2u-\min(2H,H^2/u)$. The resulting lower bound is nonincreasing in $b$, since $H$ is nondecreasing and all remaining coefficients are nonincreasing.

Fold each fine index $i=0,\ldots,18$ from a coarse corner to $\min(i,19-i)$ and orient edges toward larger folded index, positive on ties. Take $p$ at the tail and $q$ at the head. Set $L_0=10^9$ and try
\[
 \begin{gathered}
 \tau_0=\lfloor L_0\|q\|_2/\|p\|_2\rfloor,\qquad
 \tau=\lfloor\tau_0 k/1000\rfloor/L_0,\\
 k=760,770,\ldots,1250 .
 \end{gathered}
\]
Discard a scale if $b=0$ fails. Otherwise bisect the integer $L_0b$ between $0$ and the excluded upper endpoint $L_0+1$, retaining a passing lower endpoint and using lower integer midpoints until adjacent. Use the largest passing $b$ over all scales to set $\bar d_{xy}=(1+\lfloor L_0\sqrt{2-2b}\rfloor)/L_0$ in both directions. If no scale passes use the diameter $2$.

For example, take the bond $(9,0,0)\to(10,0,0)$ in fine steps from one coarse corner. The first coordinate is fixed for $t<2/19$ and free otherwise, while the other two stay fixed. For the left corner, the pair of corners and the right corner in that order, $p=(2,17,0)$ and $q=(0,17,2)$. The incomparable corners contribute at least $-8$. At $\tau=1$ both other off-diagonal coefficients are $68(1-b)\ge0$, so the test reads $2(17^2)-8-2(17^2+2^2)b=570-586b\ge0$. No scale improves it since $\tau+1/\tau\ge2$. Thus $L_0b=972696245$ and $\bar d_{xy}=.233682499$.

\paragraph{Wilson commutator.}
To reduce the commutator to nearest-neighbor hops, take a norm-attaining unit eigenvector $v_0$ of $U_w^\dagger iT U_w-iT$ and set $u_0=U_wv_0$. Anticommuting this difference with $G$ gives $U_w^\dagger[iT,D_w]+\mathrm{h.c.}$, so
\[
 \|[U_w,T]\|\langle v_0,Gv_0\rangle
 \le |\langle u_0,[iT,D_w]v_0\rangle|.
\]
Each directed hop has spin projection $(I\pm\sigma_j)/2$ commuting with the pairing change of norm $d_{xy}$. We bound twice the product of projected norms by squares with weights $w_{xy},w_{yx}=1/w_{xy}$. For $z_{xy}=\bar d_{xy}w_{xy}/2$, $h_x=\sum_y z_{xy}$, $V_{xj}=z_{x,x+\hat\jmath}-z_{x,x-\hat\jmath}$ this bounds twice the right side by the sum of forms $H_\pm(x)=h_xI\pm\boldsymbol\sigma\cdot V_x$ on $u_0,v_0$. Since $[U_w,G]=0$ it suffices to show $H_\pm\le\lambda G$, $\lambda=1.442$.

Table~\ref{tab:polar-weights} specifies the weights for each folded transverse pair $0\le i\le j\le9$. Read each string in groups of three digits, one for each step from $0,\ldots,8$ toward larger folded index. An entry $80d+e$, $0\le e<80$, gives $w_{xy}=2^{d-2}(1+e/80)$. Use one on ties.
\begin{table*}[t]
\caption{Weights for the Wilson commutator bound. Each group of three digits encodes one step. For example, at $(0,0)$ the first three steps all have code $160$, giving $w_{xy}=1$.}
\label{tab:polar-weights}
\centering
\footnotesize
\setlength{\tabcolsep}{2pt}
\begin{tabular*}{\textwidth}{@{\extracolsep{\fill}}clclcl@{}}
\hline\hline
$(i,j)$ & Weights & $(i,j)$ & Weights & $(i,j)$ & Weights \\
\hline
$(0,0)$ & \texttt{160160160727249172162160144} & $(2,2)$ & \texttt{189175025773244178174165145} & $(4,8)$ & \texttt{173166149159232172155144145} \\
$(0,1)$ & \texttt{818066160888261188169158129} & $(2,3)$ & \texttt{182169360574236169160157153} & $(4,9)$ & \texttt{182172149140241178160141130} \\
$(0,2)$ & \texttt{730453040762257188171161135} & $(2,4)$ & \texttt{187173165624241177167164146} & $(5,5)$ & \texttt{175179168142140183170159133} \\
$(0,3)$ & \texttt{730339336574249181167160135} & $(2,5)$ & \texttt{174172158630237173167164149} & $(5,6)$ & \texttt{167172169152144167169163144} \\
$(0,4)$ & \texttt{891216149617257196177158125} & $(2,6)$ & \texttt{168169144642231168166165153} & $(5,7)$ & \texttt{166164165157149166158163151} \\
$(0,5)$ & \texttt{903211137631243190175161134} & $(2,7)$ & \texttt{171168123649231167158164155} & $(5,8)$ & \texttt{168166155154158168159149149} \\
$(0,6)$ & \texttt{921211128646238173172164145} & $(2,8)$ & \texttt{174169114656231166156157154} & $(5,9)$ & \texttt{173171156139154175164148131} \\
$(0,7)$ & \texttt{931215122656236170162164152} & $(2,9)$ & \texttt{180171120651235169159158146} & $(6,6)$ & \texttt{165169168156138158169164149} \\
$(0,8)$ & \texttt{930218120655240172161151151} & $(3,3)$ & \texttt{194180175566239170160154151} & $(6,7)$ & \texttt{165163165160146159161165156} \\
$(0,9)$ & \texttt{916224121647246180166150129} & $(3,4)$ & \texttt{193181167619244180163146146} & $(6,8)$ & \texttt{165163161159152161161159156} \\
$(1,1)$ & \texttt{175057160895253186171158132} & $(3,5)$ & \texttt{180180169628238174164153150} & $(6,9)$ & \texttt{166166161148150163165158143} \\
$(1,2)$ & \texttt{169481032767245181175164143} & $(3,6)$ & \texttt{172176170642228167163161154} & $(7,7)$ & \texttt{167158163160148161152165155} \\
$(1,3)$ & \texttt{169353347573237173167161146} & $(3,7)$ & \texttt{171169170645230167154160155} & $(7,8)$ & \texttt{166158158160155162154158155} \\
$(1,4)$ & \texttt{176231157620243184177163137} & $(3,8)$ & \texttt{172166168641237169153147152} & $(7,9)$ & \texttt{168159159153156165154158145} \\
$(1,5)$ & \texttt{168219145628241180175163141} & $(3,9)$ & \texttt{179171167636241172155144144} & $(8,8)$ & \texttt{170159147155160166154145151} \\
$(1,6)$ & \texttt{167213133643236171172165147} & $(4,4)$ & \texttt{195184164150247184165141128} & $(8,9)$ & \texttt{171160145149162169153142142} \\
$(1,7)$ & \texttt{169218122653232169163164154} & $(4,5)$ & \texttt{178181167155225180167151136} & $(9,9)$ & \texttt{179163144134163177158139126} \\
$(1,8)$ & \texttt{169226118656233169162157153} & $(4,6)$ & \texttt{168175170160220170165160145} &  &  \\
$(1,9)$ & \texttt{171239120650236173167157140} & $(4,7)$ & \texttt{168165166162223168155160149} &  &  \\
\hline\hline
\end{tabular*}
\end{table*}

\paragraph{Finite matrix test.}
The square root in $G$ couples arbitrarily distant sites. To obtain a finite-range test we bound $G$ below by a rational function of $Z=G^2-I$ and move the inverse to the on-site spin matrix. Set $A_0=2.4^2$, $B_0=3.8$. The weights give $B_0\lambda-h_x>|V_x|$. It suffices to check
\[
 \begin{aligned}
 \lambda Q_0&\ge H'_\pm,\quad Q_0=I+Z/6,\\
 H'_\pm&=\lambda(1-A_0/6)I+
 \frac{(B_0-1)A_0\lambda^2}6(B_0\lambda I-H_\pm)^{-1}.
 \end{aligned}
\]
Inverting gives $H_\pm\le\lambda(A_0+B_0Z)/(A_0+Z)\le\lambda G$ since $G(A_0+Z)-(A_0+B_0Z)=(G-1)(G-1.4)^2$.

Periodicity reduces the test to all boundary twists of one cell. In $Q_0$ replace $\cos l_i$ by $1.0035\cos l_i$ to get $Q_r$. Test $\lambda Q_r\ge H'_+$ with the first $k=0,1,2,3$ axes antiperiodic, others periodic. Spin reversal and axis permutations give all signs. In uniform phase gauge, boundary signs and shifts by $2\pi/19$ give all 38th roots per axis. Since $1.0035\cos(\pi/38)>1$, independent convex averaging recovers $Q_0$ at any twist by multilinearity, preserving $H'_\pm$.

The test uses a polynomial small on most of $[-1,1]$ and rapidly increasing above one. To move any violation above one we shift the matrix slightly and round $I-(\lambda Q_r-H'_+-.0017I)/4$ to $2^{-21}$ per scalar, Pauli and hopping coefficient (nearest, ties even), obtaining $D'$. With at most 22 coefficients per row a violation forces an eigenvalue $s\ge1+.0017/4-11\cdot2^{-21}$. The Fej\'er polynomial $F(s)=(T_{128}(s)-1)/[128^2(s-1)]$ then exceeds $2.8$.

We evaluate the polynomial on representative columns for each of the four tests. Put the boundary signs on the seams from 18 to 0 and include one sign for each seam crossed. Before rounding, the six axial and twelve face-diagonal coefficients of $D'$ are respectively $\lambda r/12$ and $-\lambda r^2/48$, $r=1.0035$, times the seam signs. At each site round the on-site scalar and three Pauli coefficients separately as above.

For each $k$ sort the folded coordinates within each boundary type, giving $220,\,550,\,550,\,220$ representative sites in order. At each representative $x$ let $e$ run over its two coordinate vectors in the $\sigma_3$ basis. Let $m_x$ count the sites folding and sorting to $x$. Write $\operatorname{round}_{28}$ for rounding each real and imaginary part to the nearest multiple of $2^{-28}$, ties away from zero. For a complex vector $v$, write $C(v)$ for the sum of $\lceil 2^{28}|a|\rceil^2$ over all real and imaginary parts $a$ of its entries. Accumulate the weighted polynomial exactly between roundings,
\[
 \boxed{\begin{aligned}
 &\text{For each }k=0,1,2,3\text{ set }S_k=0.\\
 &\quad\text{For each representative }x\text{ and spin column }e\\
 &\qquad v_0=e,\qquad v_1=D'e,\\
 &\qquad v_j=\operatorname{round}_{28}(2D'v_{j-1}-v_{j-2})\quad (j=2,\ldots,127),\\
 &\qquad S_k\gets S_k+m_x C\!\left(\frac{128v_0+2\sum_{j=1}^{127}(128-j)v_j}{128^2}\right).
 \end{aligned}}
\]
Signed permutations preserving boundary types extend each pair of columns to its orbit by spin rotations (antiunitary for reflections) and seam signs. This preserves Frobenius errors over the pair. The resulting squared Frobenius norms are bounded by $2^{-56}S_k$, below $1.111,.584,.263,.127$ in order.

Each recurrence step costs at most $\sqrt2\,19^3 2^{-28}$ in Frobenius norm. On a left eigenvector at $s$, the error multiplier from step $i$ to $j$ is at most $(j-i+1)T_j(s)$ by the second-kind formula. The relative loss in the positive sum is thus $\le\sqrt2\,19^3 2^{-28}\binom{128}{2}<.31$, which would still leave norm $>.69(2.8)>\sqrt{1.111}$. This contradiction proves Eq.~\eqref{eq:mat-polar} and a gap $>.164$ on $\mathcal A_{\rm var}$ for every interpolated pairing field.

\paragraph{Response to a local change of orientation.}
A local change of orientation acts only on nearby $\mathrm R'$ modes. The phase estimate in vacuum transport depends on the sum of squared responses of these modes (Sec.~\ref{sec:matter-d}). A site trace gives a sharper estimate than applying Eq.~\eqref{eq:mat-project} to each one separately. With normalized trace over the 64 spin, flavor and particle--hole coordinates of $\mathrm R'$ at fine site $y$,
\begin{equation}
 \operatorname{tr}_y(\mathcal A_{\rm var}^{-2})
 <1.10518<.945^{-2}.\label{eq:mat-site-inv}
\end{equation}
Minimizing the squared output at fixed $w$ leaves $\|Bw\|^2$. Thus by the Schur complement $(B^\dagger B)^{-1}$ is the $\mathrm R'$ block of $\mathcal A_{\rm var}^{-2}$ up to spin rotation. Odd powers of $\mathcal J$ have zero site trace since $T$ acts on-site. In $\mathcal J=T^\dagger[A^2,T]+[p_w A,T]$ the terms have opposite particle--hole parity. Using $A^2=(1+c)/2$, $p_w A=s_{\rm w}$ and spin trace orthogonality gives
\[
 j=\operatorname{tr}_y\mathcal J^2
 =\tfrac14\sum_h\mu_h|X(y+h)-X(y)|^2<.048 ,
\]
where $\mu_h$ sums the squared Fourier moduli of $(\sum\cos l_i-2,\sin l_1,\sin l_2,\sin l_3)/G$ at $h$.

By Parseval $\sum\mu_h=1$. For $|h|^2=0,1,2,3,4$ lower bounds per displacement in units $10^{-8}$ are $52232335$, $6482431$, $565906$, $82910$, $131990$. Use the unshifted periodic $96^3$ trapezoidal rule with function errors below $10^{-14}$, reducing absolute components by $2\cdot10^{-7}$ down to zero before squaring. Continuing one variable to imaginary part $.2$ changes the numerator by at most $e^{.2}-1$, so the integrand including phase is bounded by $e^{.6}/\sqrt{2-e^{.4}}<3$. Aliases on both grids cost at most $36/(e^{19.2}-1)$.

To bound $j$ subtract from one each lower bound times $1-\bar d^2/4$ over distinct signed permutations. At the 220 sorted folded starts take $\bar d$ to be the least of $2$, $8\sqrt2|h|_1/19$, and within a cube the cosine test with $L_0=10^{12}$, sole scale $\tau_0/L_0$, terms minimized separately (use the diameter if $b=0$ fails). For axial length two also try the sum of the two edge bounds.

Let $V=p_w^2\eta$, $v_1=.010996$. Then $(B^\dagger B)^{-1}\le(D-V)^{-1}$ and $V$ is bounded by $v_1$ times the projection to $|l|\le.9$, of site trace below $.112^2$ by volume. The correction to $D^{-1}$ is at most $D^{-1}VD^{-1}/(1-v_1/(1-a))$. Summing even powers in $D^{-1}$ and $(D^{-1}-I)^2$ and splitting $D^{-1}=I+(D^{-1}-I)$ on site columns gives the following upper bound on the site trace, which is below $1.10518$.
\[
 1+\frac j{1-a^2}+\frac{v_1}{1-v_1/(1-a)}
 \left(.112+\frac{\sqrt{(1+a^2)j}}{1-a^2}\right)^2 .
\]

\paragraph{Preparing the uniform vacuum.}
We deform the uniform joined Hamiltonian to independent on-site pairs without closing its gap. The preparation $B$ uses Kato transport (Sec.~\ref{sec:matter-d}) along the reversed smooth path. Each stage lasts one unit with $0\le t\le1$. At uniform $\mathbf e_5$ move negative eigenvalues of $\mathcal N(\mathbf e_5)$ along $-[(1-t)+it]/[(1-t)-it]$ to one, a rephasing of $\mathrm R'$ and the coupled $\mathrm L'$ modes at $|l|>.34$. Add on-site pairing $tJ$ for all flavors, then decrease the original terms linearly to zero. The added pairing anticommutes with the number term by spin oddness and conjugation of scalar mixings under momentum reversal, including offsets. Its anticommutator with the other pairings is nonnegative. Thus the gap is at least $\max(1/512,t)$ while adding and one while decreasing. Norms stay below $16$ (coarse $3\pi+1.5$, fine $2.5$, rest $b_0+1/512+1$), derivatives at most $4,1,16$.

Let $o$ be the product of even paired vacua and constant registers. Call the reference state of each local factor $i$ a \emph{pin}. Let $Q_i$ project onto the orthogonal complement of pin $i$. Writing $I_j$ for the factors at coarse site $j$, we count the sites with at least one excited factor by
\[
 N_{\rm def}=\sum_j\left[1-\prod_{i\in I_j}(1-Q_i)\right]\le\sum_i Q_i .
\]
Section~\ref{sec:patch-c} gives a singlet reference for dynamical links.

\paragraph{Rounding the quadratic coefficients.}
The preparation and the final Hamiltonian both require finite hopping, but the final coarse terms require much higher accuracy. Truncate each fixed translation-invariant input at Fourier index $r'=2000C^2$ per axis of its grid. Take $C=10^6$ for preparation and the final fine matrix, $C=C_R=3\cdot10^{11}$ for the final $\mathrm R$ kinetic term and bond to $\mathrm L'$. Round these inputs once, then apply exact path coefficients, pairing fields and energy rescalings. For $B$ use rounded inputs only in local approximations. Average with negative Fourier phase on $100r'$ uniform points per axis starting at $-\pi$, also for $\langle P_0^2\rangle$. Transform $f',d_s'$, divide nonzero modes by $ij$ at frequency $j$ and fix constants by the value at zero using modes through $40r'$.

After reducing phases separately to $[-\pi,\pi)$ including offsets, we use $1000C$ terms per Machin arctangent, Taylor polynomials of degree $10^6C$ at zero for trigonometric functions and exponentials, exact plateaus and $E(t)=0$ below $1/(1000C)$. We take roots at the lower endpoint after $1000C$ bisections of $[0,10^6]$, lower half on equality. Round $\pi$, these elementary functions and final Fourier entries componentwise to nearest $2^{-500C}$, ties down, otherwise using exact arithmetic. Compute $G$ as the norm of $(\sum_i\cos l_i-2,\sin l_1,\sin l_2,\sin l_3)$ and normalize the bond by $1/(K\sqrt K)$. Include fine copy signs before rounding, round coarse scalars after fixing constants and singlet scalar before multiplying by $J$. We fill join and bond adjoints, Hermitize number blocks separately and antisymmetrize singlet pairing.

We bound Fourier tails on disks in one momentum variable of radius $u/4000$, $u=\min(t,1-t)$ in a step transition. Even for the join $t$ changes by at most $.08u$ by the coefficient bounds $308,14000$. The larger-argument exponential has modulus at least $e^{-2/.92}$ and phase at most $.16/.92$. The other has nonnegative real part for $u\ge.1$, modulus at most $e^{-9.2}$ otherwise. Thus deviation from the nearer plateau is at most $10e^{-.92/u}$. Other factors are analytic on radius $1/2000$ ($G^2$ changes by less than $.01$). Maximizing $j!(4000/u)^j e^{-.92/u}$ bounds order $j=C$ derivatives by $10^{40}(600j^2)^j$ including primitive inputs. For final coarse terms we use radius $u/80$ since argument coefficients are at most $40/3,100/3$. Relative change is below $.17$, denominator above $.075$ by splitting at $.14$, giving $10^{40}(14j^2)^j$ at $j=6C_R$.

Integration by parts at largest index $h>r'$ gives $10^{40}(r'/h)^j$ times $.3^C$ or $.252^{6C_R}$. Aliases start at or beyond $60r'$. Taylor remainders cost $(e/1000)^{10^6C}$, clipping $e^{-1000C}$, Machin and root errors before rounding at most $10^7 2^{-1000C}$. Phase errors grow linearly with $r'$, and real step denominators exceed $.1$. Allowing $10^{200}(1+r')^{12}$ for summing $26h^2$ points per shell, constants, components and rounding factors, we bound errors including first moments and first path derivatives by $e^{-1190000}$ for $C=10^6$ and $e^{-2.4\cdot10^{12}}$ for $C=C_R$.

\subsection{Changing partners without exciting the fermions}\label{sec:matter-d}

The gap lets us follow the vacuum as the pairing field changes orientation.\footnote{For a spin flip that changes the Majorana pairing see Tarantino and Fidkowski~\cite{TarantinoFidkowski}, Eq.~(8). See also Ref.~\cite{WangGu} for Majorana chains on fluctuating strings. For the proposed change of pairing as vortices move see Ref.~\cite{TPF}, Sec.~4.1 and footnote~9. For phases in bosonic rotor projectors see Ref.~\cite{HallProjector}.} The gap alone does not tell us how to superpose these vacua into a singlet. We first fix their relative phases by averaging over a reference orientation, adapting Sec.~117 of Part~VII of Ref.~\cite{OAISU5}. We then construct the finite rotation $\widehat V$ by retaining finitely many angular harmonics and evaluating the generator by quadrature. To bound the energy cost of this approximation we first compare the prepared states, then determine how far the relative rotation spreads a local observable. Together these estimates bound the matrix element coupling the trial state to excitations.

\paragraph{Vacuum phase.}
Two paths between the same endpoints can differ by a Berry phase~\cite{Simon}. Let $s,t,u$ denote configurations of the pairing field. Along the edge from $s$ to $t$ only $\mathrm R'$ and the $|l|>.34$ modes of $\mathrm L'$ participate. Let $P$ project onto the negative spectrum of the instantaneous $\mathcal A$. Since $[[\dot P,P],P]=\dot P$ and $\mathcal C P\mathcal C=1-P$, the Kato rotation~\cite{Kato} lifts to Fock transport $U(s,t)$ generated by $\mathfrak q([\dot P,P])$. Here dots denote path derivatives. Its generator has zero vacuum expectation by $\langle\mathfrak q(A)\rangle=\operatorname{tr}(PA)/2$. For $K_i=\mathfrak q([\partial_i P,P])$ we use the imaginary-valued Berry curvature $-\langle[K_1,K_2]\rangle$. Its negative flux through the triangle with weights $(1-b_1-b_2,b_1,b_2)$ is
\[
 \Phi(s,t,u)=-\tfrac12\int_\triangle
 \operatorname{tr}P[\partial_1P,\partial_2P]\,d^2b .
\]
Stokes' theorem gives $U(t,u)U(s,t)=e^\Phi U(s,u)$ on the initial vacuum $\Omega_s$. Faces at derivative breaks cancel. A symmetry can rotate a uniform reference $s$, and the resulting phase could depend on the final configuration $X$. We therefore average the logarithm of the triangle phase over a second uniform reference $t$, with normalized sphere measure $dt$ independently in each copy. Set
\[
 V_s(X)=\exp\!\left[\int\Phi(s,t,X)\,dt\right]U(s,X).
\] Closedness cancels the oriented fluxes on the tetrahedron $(s,u,t,X)$, so
\[
 V_u(X)U(s,u)\Omega_s=e^{\int\Phi(s,u,t)dt}V_s(X)\Omega_s .
\]
This phase is independent of $X$. At fixed vertex data the interpolation is continuous and piecewise smooth in the simplex weights, as required for Stokes' theorem. For each fixed reference, the lists used to define $V_s$ have linearly independent columns almost everywhere in $t,X$, so the interpolation commutes with rotations there. Antiunitaries conjugate the flux. Thus the continuous superposition transforms by a phase, trivial on $\mathrm{SU}(5)$ since it has no nontrivial characters. At discrete samples the exceptional pole rule can enter. The group average in Sec.~\ref{sec:matter-e} restores exact symmetry of the interaction.

Fix $s=(\mathbf e_5,\mathbf e_5)$ so $Bo=\Omega_s$ with constant registers. Run $V=V_s$ for unit time, adding the scalar exponent to the generator throughout. Fourier truncation can mix momentum supports. To keep the copies independent, approximate each with the other fixed at $\mathbf e_5$ on the edge and phase triangle.

\paragraph{A finite-range generator.}
To localize the generator use the preparation cutoff $C=10^6$ of Sec.~\ref{sec:matter-c} and the binomial approximation to $P=(I-\operatorname{sgn}\mathcal A)/2$,
\[
 \tfrac12\left[I-\frac{\mathcal A}{20}\sum_{j=0}^{d_*}
 \frac{\binom{2j}{j}}{4^j}
 \left(I-\frac{\mathcal A^2}{400}\right)^j\right],
 \qquad d_*=2\cdot10^{10}.
\]
Differentiate the polynomial for transport and curvature. Before Fourier rounding both vanish on the constant block. On the varying block gap $.16$ and norm 16 bound the geometric tail through two derivatives by $2\cdot10^{12}(d_*+2)^2 b^{-3}e^{-b(d_*-1)}<e^{-1279000}$, $b=.16^2/400$. Fourier rounding can couple the two blocks, so we telescope on the whole joined space with the weaker gap bound $.99\cdot10^{-4}$. Each polynomial or first derivative costs $\le5\cdot10^{12}(2.4\cdot10^{-11})^{-3}<10^{60}$. Even allowing $10^{500}$ for products, traces and lifts, the Fourier error $e^{-1190000}$ leaves error $<e^{-1150000}$ per center.

\paragraph{Finite orientation registers.}
The continuous generator acts by multiplication on rotor wave functions. Orthogonal compression to the active harmonics preserves skew-adjointness, so exponentiating still gives a unitary. For the Hamiltonian we implement the compression by a finite quadrature, with an isometry to preserve this property. Sample $S^9$ in nine uniform coordinates on $[0,1]$, each in $N_c=10^{817}$ equal midpoint bins. Spacings of the first four sorted coordinates including endpoints give the five squared moduli (uniform simplex law before discretization). The last five times $2\pi$ give the phases. Normalize evaluation on active polynomials to an isometry,
\[
 J_0 f=(N_c^{-9/2} f(v))_v,\qquad J_c=J_0(J_0^\dagger J_0)^{-1/2},
\]
counting each bin even for repeated $v$. Since $N_c>2q_b$, phase harmonics separate. Dividing out their modulus powers leaves polynomials in four spacings determined on a grid of $q_b+1$ sorted values per axis in disjoint increasing interior intervals. Thus $J_0$ is injective. Use these samples also for the reference $t$, area-weighted centroids of the $N_c^2$ barycentric subtriangles and $N_c$ midpoint steps per interval, taking right limits at homogeneous breaks.

We now split the generator into local terms. Restrict $[\dot P,P]$ and $P[\partial_1P,\partial_2P]$ with the polynomial and quadrature rules above to all primed modes and holes of this copy and split by coarse rows $y$. Lift $(Z+\mathcal C Z\mathcal C)/2$ for the skew part $Z$ of the transport row. Add $i$ times the imaginary part of the row trace in $\Phi$, including $-1/2$. Each generator $G_y$ fits radius $r_*=24497\cdot10^{22}$ since $3(2d_*+1)(2000C^2+1)+10^{10}+4<r_*$. At angular insertions Eq.~\eqref{eq:mat-project} bounds resolvents by $(.5176^2+u^2)^{-1/2}$. Integrating two against $du/(2\pi)$ gives $\|[\partial P,P]\|=\|\partial P\|\le40/(2\cdot.5176)<39$. By row rank and triangle area,
$\|G_y\|\le128K^3[19.52+3(.2501)^2 39^2]<5\cdot10^8$.

Pull back multiplication by $G_y$ with $\bigotimes J_c$ on this ball, tensoring with identity on the other copy. Set the row to zero if any register of this copy in the ball is inactive. Keep these masks even when shortening rows for estimates. Ordered products of $\exp(\sum_yG_y/N_c)$, later times on the left, define $\widehat V$.

\paragraph{Accuracy on prepared states.}
A symmetry can take the sampled vacuum away from the original ray. What matters for the gap is the energy this costs. Here we compare the two preparations in state norm. The main source of high angular momenta is a nearly dependent list of columns in the pole construction. We bound them throughout preparation since amplitude can leave and reenter the retained space.

Take one generation at identity links on the doubled antiperiodic torus, all registers active. Let $\Pi=\prod_i\Pi_i$ retain degrees through $q=q_b=10^{124}$ on each sphere $i$ and put $f=q^{-5/2}$. Compare $\psi_1=\widehat V Bo$ with a symmetry image $\psi_2$ of this or of the singlet preparation $W_{\rm s}o_{\rm s}$ of Sec.~\ref{sec:patch-c}.

For dynamical links we need the second preparation because its reference product $o_{\rm s}$ is a gauge singlet at each site. It has constant registers and fills the negative modes of the on-site copy exchange with sign $+1$ for $\mathrm L,\mathrm L'$ and $-1$ for $\mathrm R,\mathrm R'$. Call its particle--hole matrix $A_0$. In $W_{\rm s}$ we use direct compression with $\Pi$ along the straight interpolation from $A_0$ to the unscaled joined matrix with the same pairing field on both copies (the cone). We then switch copy two to an independent field, one pair of opposite corners per cube at a time, followed by the cube centers. These four corner steps and one center step, together with the cone and 22 idle steps, give 28 equal intervals. The continuous endpoints agree up to phase by the phase comparison in Sec.~\ref{sec:patch-c}.

For sides $z=10^{60},10^{62},10^{82}$, with $P_{\rm f}$ fixing only the uniform fermion vacuum,
\begin{equation}
\begin{aligned}
 \min_\theta\|\psi_2-e^{i\theta}\psi_1\|&\le x(z),\\
 \|(1-P_{\rm f})\widehat V^\dagger\psi_2\|&\le x_{\rm f}(z),\\
 x(z)&=9733927469954\,z^{3/2}f+10^{-570},\\
 x_{\rm f}(z)&=5194203784977\,z^{3/2}f+10^{-570}.
\end{aligned}\label{eq:ang-align}
\end{equation}
For each continuous trajectory $\dot\Psi=G\Psi$ after symmetry transformation, compare $\Pi b\Psi$ with evolution under $\Pi G\Pi$. We cannot simply omit the configurations where the poles vary rapidly, since the angular projection is nonlocal on the sphere. A common polynomial $0\le b\le1$ suppresses nearly singular lists. Since $[G,b]=0$, endpoints still match and the residual is $\Pi G(1-\Pi)b\Psi$. Each start costs $\|1-b\|_2$ in uniform measure. For the fermion test we may start path one with $b$ at no cost. Indeed $B$ acts only on fermions, so $bBo$ still belongs to $\operatorname{ran}P_{\rm f}$. This saves one starting error but permits excitations of the rotors.

\emph{Suppressing singular configurations.}
We measure near dependence by a radius in the space of pairing vectors. A small radius means that a small change in one orientation can move the pole appreciably. Edge lists have at most six columns, six only on a face with center and both endpoints (at most one corner changes per face). Multiply each mean by eight and subtract listed corners to get disjoint groups of independent labels. Minimize the combination norm with largest absolute label coefficient one (a fixed column has unrestricted coefficient), calling this the radius. For radius $<u$ fix a maximizing coefficient at one and expose one member of its group, conditioning on all the other labels. After projecting perpendicular to the other columns this member must lie within $u$ of a fixed point. Five projected coordinates give probability $\le5.44u^5$ by the density proportional to $(1-|x|^2)^{3/2}$. Exclude six-column radii below $L/q$, $L=27500$. Six faces per cube give excluded measure $\le(Z_1+Z_2)z^3 f^2$, with
$(Z_1,Z_2)=6(5.44)L^5(2\cdot5,5\cdot6)$
for two ordinary copies and five singlet edges, respectively. Comparing two ordinary paths instead costs at most $2Z_1$ in place of $Z_1+Z_2$.

Convolve the allowed indicator in each variable with the normalized kernel $[\sin(l\theta/2)/(l\sin(\theta/2))]^{56}$, $l=\lfloor.12q/28\rfloor$, at angular distance $\theta$. Then $b$ has degree $\le.12q$ per label and $\|1-b\|_2^2$ at most the excluded measure. For radius $<r/q$, $r=20000$, $b\le e^{-48}$ even after rotating one label by $\le.05r/q$. The combination must still move $6500/q$. For $y=l\theta<6.28$ the sine product bounds the unnormalized kernel by $e^{-2.33y^2}$. Above $6.28$ the normalized tail is $<10^{-25}$ by bounding the absolute sine ratio successively by $2.001(.8)/y,2.001/y,4/y$ on intervals cut at $8,.01l$. The radial integral with weight $[l\sin(y/l)]^8$ exceeds $.103$ by integration of $.999y^8(1-y^2/24)^{56}$ to $\sqrt{24}$. Thus up to $6.28$ each tangent displacement in scaled units is dominated in density by $1.26$ times a Gaussian of covariance $I/4.66$ in its tangent space. There are at most 16 labels in the combination and replacing chords by tangents costs $<.01$ in scaled units. The exponential moment of the squared norm in ten dimensions gives tail $\le1.26^{16}(1-16(.134)/2.33)^{-5}e^{-.134(27)^2}<e^{-49}$ at scaled distance 27.

\emph{One-site tail.}
We first bound harmonics discarded at one register $i$, even conditional on labels outside its unit neighborhood,
\begin{equation}
 \|\bar\Pi_i b\Psi\|\le c_1 f,\qquad \bar\Pi_i=1-\Pi_i,\quad c_1=.000475.
 \label{eq:ang-tail}
\end{equation}
Write $M$ for the matrix of a pole list and $c^T$ for the coefficients of label $i$ in its columns. With $M^+$ the pseudoinverse, the reciprocal of $\sigma=\|c^TM^+\|$ is the minimum combination norm at label coefficient one, 1-Lipschitz in this label. Let $U,U_2$ be the two largest $\sigma$ on distinct six-column lists this step, $B_6$ the largest on shorter lists, padding by ones. Put $S_i=\max(U,B_6)$. All these inverses depend only on labels in the eight cubes at $i$. Fixing the coefficient of $i$ itself, project it perpendicular to the remaining free combinations as above. Counting 48 faces and fewer than 55000 shorter lists gives tails $576u^{-5},660000u^{-6}$ for $U,B_6$ at $u\ge1$.

Two small radii require another coincidence. If a label of the first list is absent from the second, as occurs for different cubes, expose that label. Otherwise within one cube choose a listed corner of the first face and another of the same type, both off the second face. Only their sum enters the second list. Split the isolated coefficient (or difference) at $a^{.8}$. Below threshold fix a maximal coefficient at one, project out four columns and cover the remaining segment of length $\le16a^{.8}$ by $40a^{-.2}$ balls of radius $2a$. Above threshold project the isolated label or the half-difference conditional on the sum (uniform direction in nine dimensions, fourth inverse length moment $<411$). The second test still costs $\le108a^5$ conditional on these two labels since each residual mean has at least four members. In the upper branch average the half-difference at fixed sum, then apply this conditional bound to the second test. Thus $\Pr(U_2>1/a)\le48^2[2880a^{-.2}(2a)^6+1296(a+411a^{.8})a^5]<2\cdot10^9a^{5.8}$ for $0<a<1$. Hence $F=\max(U,10^5 U_2,10^5 B_6)$ has tail $577u^{-5}$ above $10^{50}$. Its last two entries exceed $q/r$ with combined probability $<2\cdot10^{-30}f^2$.

To detect high harmonics on $S^9$ we first look for high Fourier frequencies on circles. Rotate $i$ equally in five orthogonal planes, denoting differentiation by primes. At fraction $s$ of an edge, with $P_t=\partial_t P$, Stokes' theorem and the linear phase correction give
\[
\begin{aligned}
 \Psi'&=(\mathfrak q([P',P])+a_s)\Psi,\\
 a_s&=(1-s)a_0+s a_1\\
 &\quad+\tfrac12\int_0^1({\bf1}_{t\le s}-s)\operatorname{tr} P[P_t,P']\,dt.
\end{aligned}
\]
The endpoint connections $a_0,a_1$ are curvature integrals on edges from an averaged reference. On the cone the connection vanishes by projector exchange (Sec.~\ref{sec:matter-f}). Extract a periodic phase $u$ with $u'/u=(1-s)a_0+s a_1-i\lambda$, choosing $|\lambda|\le1/2$ for integral winding.

In the column frame $N=M(M^TM)^{-1/2}$ the displaced pole normalizes $Z(Z^TZ)^{-1}v$, $Z=N+\Delta$, $v$ the unit vector along $(M^TM)^{-1/2}{\bf1}$. Derivatives of $\Delta$ cost $\sigma$. For example, the first variation before normalization is $(I-NN^T)\Delta v-N\Delta^T Nv$, of norm at most $\|\Delta\|$ by rank one. In units $\max(1,\sigma)^j$, differentiation through $j=1,2,3$ gives bounds $2,12,104$ for the inverse Gram matrix, $1,44,730$ for the pole and $4,248,10^5$ for the final orientation. The same calculation bounds the edge tangent through two angular derivatives by $32,10^4,5\cdot10^6$ in corresponding powers of the inverse radius. Almost every circle misses rank defects by the radius tails. The affected rank per copy is $r_0=8\cdot64K^3$. The endpoint configurations have lists of at most five columns before adding the averaged reference. This addition increases inverse bounds by at most the cosecant of its angle to the span. The maximum cosecant has moments $\le320^j$ through $j=3$ by the beta law in codimension at least five and a union bound over lists. Hence Eq.~\eqref{eq:ang-curvature} below and $R'=-R\mathcal A'R$ bound derivatives of $u'/u$ by $(10^{10}B_6)^{j+1}$ for $j\le2$.

Approximate $u$ by $u_{\rm pol}$, twice its Fej\'er mean of width $.001q$ minus that of half width. This polynomial has sup norm $\le3$ and reproduces frequencies through $.0005q$. The third difference with step $a$ costs $8\min(1,(10^{11}|a|B_6)^3)$ by reciprocal Lipschitz continuity. Averaging its square for $0<a<10^4/q$ detects frequencies above $.0005q$ with multiplier $\ge1$ by Jensen's inequality. Integrating the $B_6$ tail over the local labels gives $\|u-u_{\rm pol}\|_2<10^{51}q^{-3}$. On the cone only shorter lists enter, so this difference estimate applies directly to $\Psi$.

\emph{Moving the angular contour.}
We suppress high Fourier frequencies by shifting the circle into the complex plane. The shift must shrink where an interpolation pole is sensitive to the label. Continue $\Psi/u$ to complex rotation angles. Its generator $A$ involves only this edge and $i\lambda$. At most one face has inverse above $\xi F$, $\xi=10^{-5}$. Its spatial weights sum to $<228$ by summing $d_3/\sqrt{\sum_h d_h^2}$ with $d_h$ the interval length at rank $h$ over the $19^3$ positions. Hence $\|\mathcal A'\|_1/F\le64\cdot228(1+48\xi)+8r_0\xi$ in trace norm. Call the right side $R_\theta$. The moving quarters have integrated weight $\le1/4$ against $|{\bf1}_{t\le s}-s|$. The real skew lift costs a quarter of the trace norm. Thus on the diameter of radius $.03/F$, the local resolvent and curvature estimates below give
$\|A\|/F\le1+R_\theta[1/(8\cdot.945)+32(.02338)/4]/.97<5000$.

On the disk put $a=.03$, $l=a/(1-a)$, $h_0=l(2+l)$. In the column frame $\|\Delta\|\le l\sigma/F$. The inverse Gram series bounds displacement before normalization by $p\sigma/F$ with $p=l+l^2+lh_0+(1+l)h_0^2/(1-h_0)$, using rank one for the linear term. Each normalization costs $D=1.06$ over real length since $D^2p(1+6\xi)<.043$ bounds relative displacement and $\|I-ww^T\|=1+2|\operatorname{Im}w|^2$ for $w^Tw=1$. Thus complex pairing displacement costs $\sqrt2D^3p(1+6\xi)<.066$, edge speed $\le32\sqrt2D^2(\sqrt2+2Dp)<80$, angular trace norm $\le\sqrt2 D^3(dp/da)R_\theta F<42000F$. With $g_p=.5176$, $\nu=(1-.066/g_p)^{-1}$, $I_*=\nu^2/(2g_p)$, integrating two resolvents for $P'$ and three for curvature as below gives
$\|A\|/F\le1+42000[I_*(1+.066I_*)+80\nu^3/(8\pi g_p^2)]<10^6$.

At a real angle $\theta$ put
\[
 \begin{gathered}
 D_*=\frac{q}{rF},\qquad
 h=\min(1,\max(0,10D_*-9)),\\
 y=\frac{h}{145F}.
 \end{gathered}
\]
The disks agree on overlaps by analytic continuation. Since $1/F$ is 1-Lipschitz, $|y'|\le11/145$. To estimate growth on the vertical segment, fix $F$ at its base and let $g=\langle v,Av\rangle/(5000iF)$ for a fixed unit vector $v$. The function $\log\max_{\zeta+1/\zeta=2g}|\zeta|$ is subharmonic, zero on the diameter and $\le\operatorname{arsinh}(200)$ on the arc. The arc has harmonic measure $4\arctan(t)/\pi$ at relative height $t$, so $|g|\le\cosh(7.64t)$. Taking $v$ along the state at each height gives
\[
 \begin{aligned}
 &\log\|(\Psi/u)(\theta\pm iy)\|\\
 &\qquad\le 5000 F\int_0^y\cosh(7.64 Ft/.03)\,dt\le56h .
 \end{aligned}
\]

Test one Fourier sign above $n_0=.981q$ in absolute value. For the upper shift use a row polynomial $w$ supported on frequencies $>n_0$, with $\|w\|_2=1$ on the circle. With $H=b u_{\rm pol}\Psi/u$, Cauchy's theorem gives
\[
 \int wH\,\frac{d\theta}{2\pi}
 =\int (wH)(\theta+iy)(1+i y')\,\frac{d\theta}{2\pi}.
\]
Here $|w(\theta+iy)|\le e^{-n_0y}\mathcal M|w|(\theta)$ since removing $e^{in_0\theta}$ leaves a Poisson extension bounded by the centered interval maximal function $\mathcal M$. Disjoint interval selection gives weak constant three. Applying this to $|w|{\bf1}_{|w|>\lambda/2}$ at level $\lambda/2$ and integrating $2\lambda\,d\lambda$ gives $\|\mathcal M|w|\|_2\le\sqrt{24}$. The lower shift treats the opposite sign.

A trigonometric polynomial of degree $d$ grows by at most $e^{dy}$ times its real sup norm. After both polynomial degrees, $(n_0-.121q)y\ge118D_*h$. Thus
\[
 e^{-n_0y}\|H(\theta\pm iy)\|
 \le 3 e^{(56-118D_*)h}\,
       |b(\theta\pm iy)|e^{-.12q y}.
\]
For $D_*\ge1$ the first exponential is at most $e^{-62}D_*^{-100}$. For $D_*<1$, outside the exceptional set $10^5\max(U_2,B_6)>q/r$, we have $U>q/r$. The radius test then gives $b\le e^{-48}$ on the real diameter of radius $.05r/q$. Apply harmonic measure there to the subharmonic function $\log |b|-.12q|\operatorname{Im}\theta|$ in each half disk separately. It is nonpositive on the arc, so at the shifted point it is at most
\[
 -48+48\frac4\pi\arctan\!\left(\frac{yq}{.05r}\right)
 \le -48+9h .
\]
Since $h>0$ requires $D_*>.9$, the total exponential is at most $e^{-48}$. On the exceptional set we use the bound one for the total exponential. Indeed, either $h=0$ or $56-118D_*<0$, and $|b(\theta\pm iy)|e^{-.12qy}\le1$ throughout.

Cauchy--Schwarz, the two orthogonal signs, the contour slope and the factor three cost $\le3\sqrt{48(1+(11/145)^2)}<26$. Write $Q=q/r$. The tail bounds give
$\mathbb E[F^{200}{\bf1}_{F\le Q}]<625Q^{195}$
by integrating $200s^{199}\Pr(F>s)$ to $Q$, and $\Pr(U>Q)\le576Q^{-5}$. Averaging the squared circle norms over the local labels, with all exterior labels fixed, therefore gives a root mean square error in units $f$ below
\[
 \begin{aligned}
 &26[(25e^{-62}+24e^{-48})r^{5/2}+2\cdot10^{-15}]\\
 &\qquad+11\cdot10^{-12}<5.1\cdot10^{-8}.
 \end{aligned}
\]
The last term restores the phase approximation.

Finally average the five planes over rotations. The averaged Fourier test on degree $j$ is a scalar by irreducibility, with value given by its relative rank. Subtracting traces in bidegree $(k,j-k)$ gives multiplicity proportional to $\binom{k+3}3\binom{j-k+3}3$ at frequency $2k-j$, hence relative rank
\[
 \frac{\displaystyle\sum_{|2k-j|>n_0}
         \binom{k+3}3\binom{j-k+3}3}{\binom{j+7}7}.
\]
This is the tail probability for $k$ binomial with $j$ trials and success probability $p$ of law $\mathrm{Beta}(4,4)$. For $j>q$, take $p$ within $.0094$ of either endpoint. Conditional on such $p$, Chebyshev bounds the missed fraction by $1/[4j(.0001)^2]$. The two intervals have mass at least $70(.0094)^4(1-.0094)^3>5.3\cdot10^{-7}$. Thus the averaged squared norm tests at least $5\cdot10^{-7}$ of every discarded degree. Dividing the circle bound by its square root proves Eq.~\eqref{eq:ang-tail}.

\paragraph{Adding the angular errors.}
Summing the error norms would cost the volume. To recover its square root we isolate each label's effect and estimate the overlaps of errors from different labels. Shorten smooth rows including input labels to radius $R=13\cdot10^6$ by Eq.~\eqref{eq:mat-terminal}, with total error $<10^{-2100}$. Subtract the generator with $i$ frozen at a generic value. The difference $D_i$ has norm $\le J=6\cdot10^9$ per ordinary copy or $1.5\cdot10^{11}$ on the singlet path.

To check these constants, at a changed site concavity of $x/(1+v^2x)$ with Eq.~\eqref{eq:mat-site-inv} bounds $R_v=(\mathcal A-iv)^{-1}$ by $(s_0^2+v^2)^{-1/2}$ in Hilbert--Schmidt norm per square root of rank, $s_0=.945$. Elsewhere use $w=.477$ at angular insertions. Integrate with measure $dv/(2\pi)$. Two site bounds give $I_2=1/(2s_0)$ and inserting two additional factors $(w^2+v^2)^{-1/2}$ gives $I_4=I_2/[w(w+s_0)]$. For three factors use $I_3=.643>\sqrt{I_2I_4}$ by Cauchy--Schwarz (use the fourth moment below for adjacent resolvents). In our tangent order the vacuum curvature is
\[
 \frac12\operatorname{tr}P[P_t,P']
 =\frac12\int\frac{dv}{2\pi}\,
 \operatorname{tr}(R_v^2\mathcal A_t R_v\mathcal A').
\]
Indeed for eigenvalues $a,b$ of opposite sign, differentiating the integral of the two simple resolvents with respect to $a$ gives the kernel $-[\operatorname{sgn}(a)-\operatorname{sgn}(b)]/[4(a-b)^2]$ after including the Fock factor $1/2$ and the minus sign from the derivative. Equal signs give zero (Sec.~\ref{sec:angular-checks}). Telescoping tangents and resolvents bounds edge plus triangle by $r_0[64I_2+128I_3+64(2.34)I_2+150(4I_3+6I_4)]$. Here $150=3(.25)^2 40^2/2$ includes the trace factor. Multiply by 28 on singlet edges. On the cone use inverse two through halfway, then seven after dividing by progress $t$. The rescaling term commutes with the projector, leaving effective tangent $-A_0/t$ in original units and bound $56r_0[2(7+4\cdot7^2)+98]$.

Order the labels and let $L_i$ be the product of earlier projections within $2R$ of $i$. Set $\chi=b\Psi$ and $e_i=\bar\Pi_i L_i\chi$. Telescope $1-\Pi$ at the first omitted harmonic. The generator frozen at $i$ commutes with $\bar\Pi_i$ and drops out under $\Pi$. Since $D_i$ is supported within $2R$, earlier projections outside this ball pass through it and are absorbed by $\Pi$. Thus the residual for the shortened generator is $\Pi\sum_i D_i e_i$, whose squared norm is at most
\[
 \sum_{i,j}\langle\bar\Pi_i L_i\chi,
                 D_i^\dagger D_j\bar\Pi_j L_j\chi\rangle .
\]
For each $i$ there are at most 686 labels through distance three in the maximum norm. Their individual contributions are bounded by $J^2 c_1^2 f^2$ by Eq.~\eqref{eq:ang-tail}. At larger separations the local random variables $S_i,S_j$ depend on disjoint sets of labels. We use independence only for these variables under the original product measure. The error vectors share the same state and the same polynomial $b$.

\emph{Overlapping supports.}
For distances above two, no pairing insertion sees both labels. Apply two plane derivatives per label to the angular equation for $\Psi$. For a connection with $k\le4$ angular indices including its own there are at most $2^k(k+2)!$ resolvent terms, with at most $k+2$ resolvents of norm $\le40$ on the varying block and one trace rank $\le2r_0$. Allow $10^{10}$ per angular derivative on the insertions, times the corresponding inverse radius, and $10^{6k}$ for reference moments by H\"older in codimension at least five. For $2\le k\le4$ this costs at most $10^{29k}$ times the inverse factors, even including a tangent of norm 32. At $k=1$ the single-label estimates above give the same bound. The product rule (at most 15 partitions) bounds the mixed derivative by $10^{119}S_i^2S_j^2$. The latter inverse factors cost $<10^7$ in $L^2$ by independence. The sphere Laplacian is the sum of squares of 45 plane derivatives, with eigenvalues $-j(j+8)$ on degree $j$. Applying both Laplacians bounds the joint tail of $\Psi$ above $.40q$ in both labels by $45^2\,10^{126}/(.40q)^4$. Since multiplication by $b$ increases degree by at most $.12q$ per label and is contractive, we obtain
\[
 \|\Pi_i^{>.54q}\Pi_j^{>.54q}\chi\|
 \le T_2,\qquad T_2=10^{132}q^{-4},
\]
where the superscript selects degrees above the indicated threshold.

We will also use the single-label generator bound
$\|\partial_i^k G\|\le(10^{21}S_i)^k$ for plane derivatives $1\le k\le3$ of the unshortened generator. For the transport part subtract its value at the base point in the disk of radius $1/(20000 S_i)$. The frame estimate there gives pairing change below $.001$, tangent norm below 100 and resolvent norm below 40 on the varying block. Telescoping $[P_t,P]$ with one changed insertion of rank $\le2r_0$ bounds the difference in lift norm by $10^{15}$ including the time rescaling. Cauchy's bound is then $k!\,10^{15}(20000 S_i)^k$. For the phase differentiate the endpoint connections minus the curvature integral along the uncorrected edge, as in the formula for $a_s$. The same endpoint and resolvent estimates apply with $S_i$ in place of $B_6$.

For separations $3<|i-j|_\infty\le4R$, smooth $D_i^\dagger D_j/J^2$ in $i$ to degree $.01q$ by the previous kernel with power 256 and $l=\lfloor.01q/128\rfloor$. The smoothed multiplier has norm $\le1$. Against $\bar\Pi_i$ it forces the $j$ input above $.54q$ in $i$, costing $T_2$ since $L_j$ commutes with both degree tests. The smoothing error is $\le2$ everywhere and $<10^{-50}$ outside $E=\{S_i>10^{23}\}$. Indeed the kernel mass beyond $10^{-112}$ is $<10^{-100}$ by radial integration. On the shorter arcs use the generator derivative bound, doubling $S_i$ by reciprocal Lipschitz continuity. Here and below one can restore the unshortened generators for differentiation at uniform cost $<10^{-2000}$.

On $E$ remove from $L_j$ the at most 54 projections on labels within one step of $i$. Each such label is more than two steps from $j$, so orthogonal telescoping on $\bar\Pi_j\chi$ costs at most $\sqrt{54}\,T_2$. The remaining projections commute with $\mathbf1_E$ and may be dropped in norm. Since $E$ is exterior to the unit neighborhood of $j$, Eq.~\eqref{eq:ang-tail} gives
\[
 \|\mathbf1_E e_j\|\le\sqrt{54}\,T_2+c_1 f\sqrt{\Pr(E)}.
\]
Consequently, using $\Pr(E)<10^{-107}$,
\[
 \begin{aligned}
 &|\langle D_i e_i,D_j e_j\rangle|/J^2\\
 &\quad\le c_1 f\left(T_2+10^{-50}c_1 f+2\|\mathbf1_E e_j\|\right)\\
 &\quad<10^{-40}f^2 .
 \end{aligned}
\]

\emph{Disjoint supports.}
Beyond $4R$ the even multipliers commute with one another and with the opposite projections. Moving them across the inner product and using idempotence gives
\[
 \begin{aligned}
 &\langle D_i e_i,D_j e_j\rangle\\
 &\quad=\langle L_i\bar\Pi_i\bar\Pi_j D_j^\dagger\chi,\,
         L_j\bar\Pi_i\bar\Pi_j D_i^\dagger\chi\rangle .
 \end{aligned}
\]
Drop $L_i,L_j$ in the two norms. In the trajectory replace the smooth generator by
\[
 G(i,j_0)+G(i_0,j)-G(i_0,j_0)
\]
with generic frozen labels $i_0,j_0$, and use the corresponding single-variable differences in the multipliers. The replacement is exact for the shortened generator because no row sees both labels. Restoring the smooth rows and applying Duhamel's formula costs $<10^{-2000}$ including the multiplier. Mixed derivatives of the replacement generator vanish.

Let $F_{ij}$ be either resulting adjoint multiplier applied to the resulting trajectory, before multiplying by $b$. Let $S_k^*$ maximize $S_k$ over the stages and symmetry frames in use. The local sets of labels remain disjoint and $\Pr(S_k^*>s)\le3\cdot10^{20}s^{-5}$. For plane differences $\Delta_k$ of steps $a_k$ we have
\[
 \begin{aligned}
 &\|\Delta_i^3\Delta_j^3 F_{ij}\|\\
 &\quad\le64\cdot10^{16}\prod_{k=i,j}
       \min\{1,(10^{23}|a_k|S_k^*)^3\}.
 \end{aligned}
\]
To see the product, differentiate the unitary evolution by ordered insertions of the generator derivatives. Every insertion uses one label only. For fixed ordered lists of $i$ and $j$ insertions, the interleaved time simplices partition the product of the two simplices. Bounding the intervening unitaries by one therefore multiplies the two one-label estimates. For each label the sum over partitions at orders zero through three costs $1,2,6,22$ for total time at most two, besides $(10^{21}S_k^*)^n$ at order $n$. On a short arc $10^{23}|a_k|S_k^*<1$ the inverses at most double over three steps. Integrate the third derivative there, including the product rule on the multiplier and allowing $10^{16}$ for its size. On a longer arc use the sum of the absolute difference coefficients, eight, without differentiating in that label.

Average each step independently from zero to $20/p$, $p\ge q/11$. At frequency $|m|>p/10$, Jensen's inequality gives mean squared multiplier at least $(2-2\sin v/v)^3\ge1$ with $v=20|m|/p$. For a unit degree-$j$ harmonic with $j>p$, the Laplacian gives total squared derivative norm $j(j+8)$ over the 45 planes. Since each frequency is at most $j$ in modulus, the sum of the 45 high-frequency weights is at least $[j(j+8)-45(p/10)^2]/j^2>1/2$. The two tests commute. By independence, each label contributes to the squared norm a factor at most
\[
 \begin{aligned}
 &64\cdot90\,\mathbb E\min\{1,(20\cdot10^{23}S_k^*/p)^6\}\\
 &\quad\le64\cdot90\cdot6(3\cdot10^{20})
       (20\cdot10^{23}/p)^5\\
 &\quad<10^{160}q^{-5}.
 \end{aligned}
\]
As $b$ has low degree in each variable,
$\|\bar\Pi_i\bar\Pi_j bF_{ij}\|
 \le\|\Pi_i^{>p}\Pi_j^{>p}F_{ij}\|$
for $p=.8q$. This proves a bound $10^{177}q^{-5}+10^{-2000}$ on each of the two projected norms.

There are $2z^3$ labels. Thus we obtain at most $2z^3(10^{177}q^{-5}+10^{-2000})$ for distant pairs after square root. The others give $<.02J z^{3/2}f$ since $2[686 c_1^2+2(8R+1)^3 10^{-40}]<.02^2$.

\paragraph{Returning to the sampled generator.}
Replacing direct compression by sampling on the ordinary path gives integrated operator error $\le10^{100}z^3 q^2/N_c+10^{-1200}$, $m\le z\le10^{82}$, for any subset of centers on active registers. Weight uniform measure by the squared norm of a normalized polynomial input. Integrating phases gives a polynomial density of degree $\le q+3$ for each squared modulus $u$, bounded by $8(q+4)^2$ by Markov's inequality. After Eq.~\eqref{eq:mat-terminal} each row uses $<10^{23}$ labels. Let $d$ be the chord displacement to the midpoint sample of one rotor. Spacings change by at most $2/N_c$, so
\[
 d^2\le10^4\sum_{u}
 [N_c^{-2}+\min(N_c^{-1},N_c^{-2}/u)]
\]
with the sum over the five moduli squared. Splitting the integral at $1/N_c$ gives $\|d\,g\|_2\le10^6(q/N_c)\|g\|_2$ for every active polynomial $g$, including vector coefficients, since $1+\log N_c<10^4$. Thus the maximum displacement $D$ over the row, including the reference, has weighted $L^2$ norm $\le10^{24}q/N_c$.

Identify sampled functions with functions constant on each bin. Expand $J_0g$ along the shortest rotation to the sample. At each point freeze its generator, with each of the 45 plane coefficients bounded by $2d$. A product of $k$ plane derivatives preserves the polynomial space and has norm $\le q^k$. Apply the weighted bound to one factor $d$ and use $\sup d<10^3/\sqrt{N_c}$ on the others. This gives
\[
 \begin{aligned}
 \|J_0-I\|&\le 90\cdot10^6\frac{q^2}{N_c}
 \sum_{k\ge1}\frac{(90q\sup d)^{k-1}}{k!}\\
 &\le\epsilon,\qquad \epsilon=10^{12}q^2/N_c ,
 \end{aligned}
\]
where $I$ is the continuous inclusion in the same $L^2$ space. Consequently $\|J_0^\dagger J_0-I\|\le2\epsilon+\epsilon^2<3\epsilon$. Spectral calculus gives $\|(J_0^\dagger J_0)^{-1/2}-I\|\le6\epsilon$, hence $\|J_c-J_0\|\le10^{14}q^2/N_c$ per register.

It remains to compare the row multipliers at the sample and at the continuous point. For the largest reciprocal least singular value $T$ of the latter lists, including the reference, $\|T\|_2\le10^{20}q$ under the same weight. Indeed $T>s\ge4$ requires a normalized combination of norm $<1/s$. Some coefficient other than that of the fixed reference must have modulus at least $.02$. For a mean coefficient above $.005$ expose an unlisted corner. Otherwise expose a large explicit coefficient, subtracting the listed corners from the mean. Projecting away the other columns forces the exposed vector into a shifted four-ball of radius $a=1600/s$. Test three of these coordinates by successive rotations against a separate pivot coordinate of modulus $\ge1/\sqrt{10}$. Each circle density is at most $2q+1$ times its mean by Fourier Cauchy--Schwarz. The allowed fraction is at most $5a$ since the pivot has modulus $\ge1/\sqrt{40}$ even at the third test, retaining the larger member of each rotated pair. The probability is thus $\le10\cdot4(15qa)^3<10^6(qa)^3$ per choice. Sum over the exposed labels and $<10^{35}$ lists and integrate the tail.

For $DT<10^{-10}$ the column frame changes by at most $3DT$, the pole by $30DT$, the interpolated orientation by $400DT$ and its path derivative by $10^8DT$. The resolvent formula then bounds the row change by $10^{40}DT$, valid elsewhere by boundedness. Test the row between two active polynomials. Cauchy--Schwarz puts $D$ on one and $T$ on the other. Telescope the evaluation maps on both sides using the bounds above. The time and triangle quadratures use the second derivative bounds on each smooth piece, with cells crossing derivative breaks of total measure $<10^4/N_c$. This gives the asserted sampling error.

In units $z^{3/2}f$ the sampling error is below one, the residual below $10^{10}$ by $.02(1.5\cdot10^{11}+12\cdot10^9)$ plus distant pairs. Adding $2\sqrt{Z_1+Z_2}<9.34\cdot10^{12}$, or half for the fermion test, proves Eq.~\eqref{eq:ang-align}.

\paragraph{Range of the comparison.}
A small error in the state need not be small after acting with an extensive Hamiltonian. We will instead bound how many local terms can produce the same excitation. For this we evolve a local operator $O$ by the relative rotation between preparations. On active registers at identity links use the smooth generators with sampling and compression, $10^{60}\le z\le10^{82}$. In either direction $O_{\rm ev}$ admits a local approximation $O_{\rm loc}$ with added radius $D'$ satisfying
\begin{equation}
 D'=195571944526,\quad
 \|O_{\rm ev}-O_{\rm loc}\|\le10^{-1600}\|O\|.
 \label{eq:ang-radius}
\end{equation}
Radii use maximum norm about the symmetry-transformed center, with final radius below $10^{12}$. Section~\ref{sec:angular-checks} details the numerical bounds.

\emph{Spatial derivatives.}
To differentiate smoothly in momentum, complete $H=\mathcal A_{\rm var}$ on the fine grid. Pin coarse modes. On $|l|\le.34$ give all sixteen $\mathrm L'$ flavors kinetic term $-s_{\rm w}$ and spin-singlet pairing $B(y)=.135e^{\nu-\nu/y}$, $\nu=2.5$, $y=1-|l|^2/.34^2$, zero outside. Opposite endpoints on 1000 equal intervals give squared energy $\ge.165^2(1-y)+B(y)^2>.1^2$, hence cone gap $>.099$. Restore the original cone rotation as $U_c U_{cr}^\dagger U_r$, using the completion, its uniform reference and the actual uniform reference. The references cancel on the varying block, the first two factors on its complement, even after compression by evenness and preservation of constants.

Shift fine momentum along one axis. On-site terms stay fixed and unit hopping phases preserve the gap bounds. Flat cutoffs keep all derivatives block diagonal. With $\Delta=2\pi/(19z)$ and axial position $Y$, conjugation by $e^{i\Delta Y}$ shifts by $-\Delta$. Integrating successive differences bounds iterated commutators with $e^{i\Delta Y}/\Delta$ by derivatives. At periodic separation $\ge d$ with $d\le19z/100$, each commutator gains at least $1899d/1900$ by the chord formula. For a series $Q$ bounding derivatives divided by factorials the axial row tail is bounded by
\begin{equation}
 L(Q)=\min_{1\le j\le120} j![t^j]Q(t)/(1899d/1900)^j .
 \label{eq:mat-chord}
\end{equation}
Sum squares over the three separating axes. For background changes telescope inverses and stop at the changed insertion. At radius $p^2/2+4$, $p=5000$, Sec.~\ref{sec:matter-e} gives through 28 stages
\begin{equation}
 84p\,10^{40}(.285)^p<10^{-2680}.
 \label{eq:mat-terminal}
\end{equation}
Indeed derivatives of $B(y)$ scale by $1.5(.2/.34)^j\le1$ relative to that estimate, which allows even tangents of norm 201.

On the varying block let $R_u=(H-iu)^{-1}$ and $H_j$ be the $j$th axial derivative divided by $j!$. We use
\begin{equation}
 \|H_j\|\le h_j,\quad \|H_j R_u\|\le a_j\phi_u,\
 \phi_u=.249/\sqrt{.249^2+u^2}.
 \label{eq:mat-jets}
\end{equation}
Obtain $h_j,a_j$ before and after division by the lower weight $W$ from the square completion after Eq.~\eqref{eq:mat-project}, weakening $.5176$ to $.428$ and capping $W$ at $.249$. Indeed $H^2\ge W^2$ gives $\|(W^2+u^2)^{1/2}R_u\|\le1$. Use the switch recursion through order 120. Through order 20 retain signs on $.001$ intervals in $[.01,.99]$ by midpoint expansion through 31. Partial summation bounds axial coefficients by the largest absolute radial partial sum at maximal axial momentum. Combining mixing and spin in quadrature gives first pairs $(1.040,4.288),(6.200,27.210)$.

\emph{Local curvature.}
A bound on the curvature controls how much the phase correction can spread an operator. For the phase at fine site $y$ put $m_j=\operatorname{tr}_y|H|^{-j}$ and let $M$ compress $H^{-2}$ to $\mathrm R'$. Use $m_2<1.10518$ from Eq.~\eqref{eq:mat-site-inv}, $(M-I)^2=M(M+M^{-1}-2I)$, $\operatorname{tr}_y M^{-1}\le1+.093872(.112)^2$ and $\|M\|\le.5176^{-2}$. Since $\kappa\le1$ bounds the left component by the right, $m_4\le2\operatorname{tr}_y M^2<3.22$. For unit pairing tangents $B_1$ at $y$ and $T$ global,
\begin{equation}
 |\operatorname{tr}P[\partial_{B_1}P,\partial_TP]|/2
 \le64(.02338).
 \label{eq:ang-curvature}
\end{equation}
The spectral kernel between energies $a,b$ is, up to sign, $[\operatorname{sgn}(a)-\operatorname{sgn}(b)]/[4(|a|+|b|)^2]$. Their magnitudes lie in $[.164,1.71]$ by the gap and the unpaired resolvent bound $\max_{0\le t\le1}(E+\sqrt{t(1-t)})/(E^2-t)<1$ on $\mathrm R'$ for $E\ge1.71$.

Subtract the polynomial of degree 17 in Sec.~\ref{sec:angular-checks}, odd in the first energy and even in the second. Rotate the hole spins by $J$ as a change of basis. The kinetic and mixing terms then carry the particle--hole sign $\tau_z$, and the ten Hermitian pairing matrices on $\mathrm R'$ anticommute with $\tau_z$ and satisfy the Clifford relations by real linearity and unitarity of $\mathcal N(X)$. A nonzero cyclic trace requires an even number of pairings, counting both tangents, hence an odd number of kinetic factors (including mixings). Identical on-site pairings cancel in pairs through tangents by anticommutation. With fewer than ten Clifford vectors, conjugation by a perpendicular one reverses the trace. Only degree 17 survives, eight pairings separated by nine kinetic factors in 17 placements. Each right kinetic factor contributes at most $1/2$, as does an adjacent pair after subtracting $I/2$ by lower-degree cancellation. Isolated ends at $y$ give $.31$ by trace Cauchy--Schwarz using $\langle s_{\rm w}^2\rangle<.092$. This gives $<.002016$ per coordinate. Approximate the residual in $x=|a|,y=|b|$ before antisymmetrizing by 16 Chebyshev products. Taylor subdivision bounds half the sum of squared factors by $.00565(.25+x^{-4})$. The remaining error times $(x+y)^2$ has absolute Laurent sum $<7\cdot10^{-9}$. Trace Cauchy--Schwarz and $(x+y)^{-2}=\int_0^\infty t e^{-t(x+y)}dt$ thus add $.00565(.25+m_4)+7\cdot10^{-9}m_2/4$.

\emph{Propagation.}
Group tangents by unit cubes, sharing boundary weights equally. Every compressed angular register read by a row counts in its support, even when its orientation is unchanged on that step. Restrict fermion indices and freeze exterior orientations at successively larger radii. Each difference contains a distant endpoint or a resolvent reaching the changed region. Apply Eq.~\eqref{eq:mat-chord} there and Eq.~\eqref{eq:ang-curvature} to the local phase. Section~\ref{sec:angular-checks} bounds each increment.

Iterate the commutator integral over overlapping rows. At each step treat terms disjoint from the current support as an isometry, removing from further evolution all rows touching that support. Thus rows two steps apart are disjoint. Weight displacements $i$ by $e^{\lambda i_1}$ along each signed axis. For angular changes take $\lambda=.096$ through radius 92 (label 91), and for the cone take $.08$ through radius 180. Time ordering then gives exponential decay beyond the distance traveled at the rate fixed by the weighted row sums.

Include the smaller terms through radius 3500 by Duhamel interpolation. The repeated contributions are bounded by geometric series with ratios below $.715$ for angular changes and $.31$ for the cone. The propagation distances for an opposite-corner step, the mean step, ordinary transport and the cone are bounded respectively by $20504132001$, $21679064001$, $41818876001$ and $23739956520$.

The two boundary regions and end blocks cost $<200000$ lattice steps. A $5\cdot10^6$ buffer gives error $<10^{600}e^{-.003(5\cdot10^6-200000)}<10^{-4000}$ including $10^{492}$ center pairs. Longer rows from 3500 through Eq.~\eqref{eq:mat-terminal} contribute $<10^{-83}$ at radius $s_0=12660000$. Each Duhamel insertion adds $2s_0$ at cost $2[2(10^{12}+s_0)+1]^3 10^{-83}<10^{-44}$. Stop at 48 with remainder below $10^{-1900}$ by isometry. At first restriction failure sum over all centers once and retain the exact subsequent evolution.

Each homogeneous rotation adds $8\cdot10^9$ in radius. Summing axial derivatives divided by factorials through order 3600 with weights $(1/864000)^j$ gives a bound $e^{331}$ on the evolution. Fourier summation by parts then bounds the tail by $10^{-2800}$, also for the positive square root on the excited subspace.

Add four opposite-corner steps, one mean, one ordinary and the cone, two homogeneous products, $(7\cdot49+19)$ buffers and $7\cdot96s_0$ for the longer rows. This gives Eq.~\eqref{eq:ang-radius}. For two ordinary paths, independence and successive exterior traces require only one ordinary radius per path.

\paragraph{Charge on constant inputs.}
The electric energy differentiates the preparation through site rotations. For charge $G_x$ at site $x$ take a generator of norm one in the defining representation. Let $P_{\rm const}$ fix constant registers, allowing arbitrary fermions and spectators. On both copies of three generations, $m\le z\le10^{62}$,
\begin{equation}
 \|G_x\widehat V P_{\rm const}\|<10^{13} .
 \label{eq:ang-charge}
\end{equation}
Diagonalize the generator into five plane rotations of speeds $\le1$. Differentiating the Kato commutator and endpoint connections bounds one edge by $r_0[k(5000+128k)+64k^2]S_i<44780170730S_i$ with resolvent bound $k=2.34$. Since $\Pr(S_i>s)\le661000s^{-5}$, $\|S_i\|_2<20$. Apply Duhamel's formula for six registers and add bare fermion charge $<10^9$. Harmonic projection commutes with charge.

Even through two passages with an intervening fermion contraction, the disk of radius $1/(20000S_i)$ and endpoint formula bound third differences by $8\min(1,(10^{12}|a|S_i)^3)$ for step $a$. Plane averaging gives one omission $<10^{39}f$. Use this through $4R$ and the separated bound beyond, without $b$. Including final projection and sampling gives error $<10^{-150}$, below one even multiplied by the unrestricted charge bound $6q_b+10^9$.

With fixed masks and $\le10^{32}$ centers per copy the charge bound becomes $10^{23}$. Sum the selected rows before differentiating, retaining the row projection in the scalar trace. The first two generator derivatives cost $r_0(10^9 S_i)^k$, $k=1,2$. Thus $\mathbb E S_i^4<10^6$ bounds the second trajectory derivative by $10^{36}$, and the sphere Laplacian gives omission error $45\cdot10^{36}/q^2$ per label. Summing over $<10^{56}$ labels with incident strength $\le10^{32}$ costs below $10^8$ even after multiplication by $7q$. For local constant inputs restrict the conjugated charge by Eq.~\eqref{eq:prop-halo} before adjoining exterior constants.

\paragraph{Coupling the trial state to excitations.}
We can now convert the state error in Eq.~\eqref{eq:ang-align} into the matrix element that mixes the trial state with its orthogonal complement. Positivity saves a factor of the square root of volume. On sides $z=10^{60},10^{62}$ undo $\widehat V$. The unscaled uniform fermion excitation energy and register count are sums of positive terms $C_j=d\Gamma(D E_j D)$ and $C_j=\sum_{\rm copies}(1-P_j)$, respectively. Here $D=\sqrt{\mathcal A_+}$ uses the positive part of the uniform matrix, $E_j$ selects cell $j$, $d\Gamma$ sums occupied quasiparticle energies and $P_j$ selects constant registers. The respective row norm bounds are $L=1.0745\cdot878074,2$. For fermions use $\operatorname{tr} E_j\mathcal A_+$. At $|l|\ge.34$ trace and determinant of the squared fine matrix bound mean absolute energy by $\sqrt{2p+1+2\sqrt p}/2$ with $p=p_w^2$. This averages below $1.07$ by concavity and $\langle p\rangle<.86138$ (Sec.~\ref{sec:matter-e}). Allow $1.5$ extra on the low ball and $120\cdot17$ for coarse and bond terms.

For either sum $G$ put $Y=\|G\phi\|$ on the transformed trial vector $\phi=\widehat V^\dagger\psi_2$ at distance $\le h$ from $\ker G$. For the fermion sum we may take $h=x_{\rm f}(z)$, since its kernel allows all rotor states. For the register sum we use $x(z)$ even on this input. Then $\mu=\langle G\rangle\le hY$ and $\sum_j\|C_j\phi\|^2\le L\mu$. Return to the trial product basis by Eq.~\eqref{eq:ang-radius}, with $D$ replacing the ordinary homogeneous factor. Each nonempty excitation pattern comes from at most $\mathcal V=(2D'+1)^3$ centers. The vacuum coefficient of the sum is $\mu$. Cauchy--Schwarz for each remaining pattern, followed by the sum of squares, gives
\[
 \begin{aligned}
 Y&\le hY+\sqrt{\mathcal V LhY}+z^3 10^{-1500},\\
 Y&\le Y_z(h,L)=\frac{\mathcal V Lh+2z^3 10^{-1500}}{1-2h}.
 \end{aligned}
\]
Positivity enters on the exact rows before spatial localization.

Both smooth preparations give the same vacuum on $\mathrm L$ and on $\mathrm R$ above $|k|=1.2$. These modes remain separate and angle independent after compression. Remaining energies scale by $\delta$. The attenuation in Sec.~\ref{sec:matter-e} multiplies the rotated terms by a common contraction. After centering, the mismatch contributes at most $\beta\delta$ times the unrotated $\mathrm R$ kinetic term below $1.2$, $\beta=m^{20}/N_c$. On the uniform vacuum the centered kinetic term's norm is $\le2.76z^{3/2}$ per generation since the variance is at most half the squared particle--hole Hilbert--Schmidt norm and $180(1.2)^2(1.200001)^3/(6\cdot3.14^2)<2.76^2$. Restoring the trial costs $10^4z^3x(z)<.01z^{3/2}$. Projecting off the trial gives orthogonal outputs across generations before averaging. The triangle inequality preserves the resulting bound under the symmetry average. Thus the norm of the centered column of the joined Hamiltonian in lattice units divided by $z^{3/2}$ is bounded by
\begin{equation}
\begin{aligned}
 &\frac{\sqrt3\,\delta}{z^{3/2}}
 [Y_z(h,1.0745\cdot878074)+Y_z(x(z),2)]\\
 &+5\beta\delta+10^{-380}
 <\begin{cases}593\cdot10^{-302},&h=x(z),\\
 316\cdot10^{-302},&h=x_{\rm f}(z).
 \end{cases}
\end{aligned}\label{eq:ang-price}
\end{equation}
The additive term covers remaining density errors below $10^{-580}$ per center. The bound with coefficient 316 is for the sum acting on a single common trial input, as in Sec.~\ref{sec:patch-c}. It improves only the fermion contribution. Neither column estimate bounds the Hamiltonian on arbitrary inputs.

\subsection{From the paired state to the Hamiltonian}\label{sec:matter-e}

In the ideal Hamiltonian of the Letter the rotation $V(X)$ carries the uniform vacuum to the paired vacuum at $X$. The conjugated rotor projector $VP_jV^\dagger$ makes the fermions follow $X\to X'$ by $V(X')V(X)^\dagger$. On finite registers the rotation $\widehat V$ is still unitary, so conjugation preserves the spectrum of the decoupled Hamiltonian. The rotated vacuum, however, need no longer be a singlet. To obtain the physical interaction we next localize the rotation separately at each center and average the densities over the symmetries before gauging. Sections~\ref{sec:matter-f} and~\ref{sec:patch-b} control the effect of these steps on the gap.

\paragraph{Setting the relative speeds.}
To slow the auxiliaries without changing the vacuum, start with the smooth joined matrix at $\mathbf e_5$. Multiply terms independent of $\mathrm L$ by $\delta$ and the $\mathrm L$--$\mathrm R$ mixing by $(1+\delta)/2$ as in Eq.~\eqref{eq:mat-final}. For $|k|\le1.2$ the resulting matrix $\mathcal A^\delta$ leaves the light modes and join unchanged and scales the rest of this momentum sector uniformly by $\delta$. Above $1.2$ the $\mathrm R$--$\mathrm L'$ bond vanishes and the coarse block $h$ becomes
\[
 h^\delta=\tfrac{1+\delta}2 h+
 \tfrac{1-\delta}2\mathrm{diag}(h_{\mathrm{LL}},h_{\mathrm{LL}}).
\]
The terms commute and the diagonal matrix has absolute value $\le|h|$. Each eigenvalue keeps its sign and at least a fraction $\delta$ of its magnitude. Hence the unscaled preparation suffices.

For the gap comparison retain the join and sum over both copies. With $Q_{b,j}=1-P_j$ (including inactive states), the parent on finite registers and its preparation are
\begin{equation}
 H_*=\widehat V\left[\mathfrak q(\mathcal A^\delta)
 +\delta\sum_j Q_{b,j}\right]\widehat V^\dagger,\quad W=\widehat V B .
 \label{eq:mat-parent}
\end{equation}
The vacuum $Wo$ has energy $E$. Since $B$ maps initial annihilators to vacuum annihilators, the joined gap and excitation count give $W^\dagger(H_*-E)W\ge(\delta/512)N_{\rm def}$. With ideal rotations all symmetry images share a vacuum ray. Their average retains the gap bound on its orthogonal complement. For the finite registers Eq.~\eqref{eq:ang-price} bounds the coupling of the trial state to excitations.

\paragraph{Constructing $h_j$ on the original copy.}
Exponentiating a finite-range generator can spread a local operator arbitrarily far. To obtain strictly finite range we keep only nearby generators and approximate each time step by a contraction. We do this separately at each center $j$. On the test torus use the final cutoffs of Sec.~\ref{sec:matter-c} at $\mathbf e_5$ with factor $\delta$ throughout. All $\mathrm L$ terms, including the temporary mass, lie outside $h_j$. Group $\mathrm R$ kinetic and fine terms separately by site rows, taking Hermitian parts. Assign the $\mathrm R$--$\mathrm L'$ bond and adjoint to the fine endpoint cell. Lift to Fock space and add $\delta Q_{b,j}$. Leave the commuting $\mathrm R$ kinetic term unchanged. For each other term $O$ replace $\widehat V O\widehat V^\dagger$ by $M_j O M_j^\dagger$, with $M_j$ the ordered product of $N_c$ factors, later times on the left,
\[
 c_* I+Z/N_c,\quad c_*=\sqrt{1-m^{20}/N_c^2},\quad
 Z=\sum_{|y-j|_\infty\le\Delta_H}G_y ,
\]
with $\Delta_H=r_H-r_*=3\cdot10^{22}$. The coarse fields commute with $M_j$. We keep the contraction $c_* I$ even on steps with $Z=0$ so that every rotated term has the same scalar attenuation in the comparison below. To remove the preferred orientation, average the resulting sum $\widetilde h_j$ with normalized Haar measure on the group of Sec.~\ref{sec:matter-a},
\[
 h_j=\int_{\mathcal G} g\,\widetilde h_{g^{-1}j}\,g^{-1}\,dg .
\]
The index $g^{-1}j$ accounts for spatial rotations. Antiunitaries act real linearly and reflected parity drops out by evenness. Each active projector is conserved. Lift densities before summing over centers. All partial paths fit radius $r_H$ by the polynomial bound and $2000C_R^2+10^{12}<r_H$. Since $2r_H+2<m$, moving the antiperiodic seam outside this ball by site parities leaves only endpoint signs. Products, masks and attenuation thus lift unchanged.

\paragraph{Strength and accuracy.}
To bound propagation we use, per generation before and after averaging,
\begin{equation}
 \|h_j\|\le236000\delta .
 \label{eq:mat-strength}
\end{equation}
Each factor contracts since $Z$ is skew and $\|Z\|\le Z_*=10^9(2\Delta_H+1)^3<m^{10}$. Paired eigenvalues $\pm\lambda$ give a lift norm of one quarter the trace norm. To bound the trace norm of a fine row we use its Gram matrix, the momentum average of the squared symbol. For $A_i=2(1-\cos l_i)$ expand the Wilson factor $1/G=(1-x)^{-1/2}/5$, $x=(48-\sum_{i<j}A_iA_j)/50\le.96$, through order 300. Averaging $A_i^k$ as $\binom{2k}k$ gives $.86134<\langle p_w^2\rangle<.86138$, bounding the tail by 25 times its first term. Hence diagonal blocks are bounded by $.863,1.863$ and off-diagonal singular values $\langle zp_w^2\rangle>.857$, giving trace norm $<64\cdot2.145$ per fine site. Indeed for diagonal bounds $a,b$ and off-diagonal lower bound $d$ the factor multiplying 64 is at most $\sqrt{a+b+2\sqrt{ab-d^2}}$, as seen by replacing the diagonal blocks by their upper bounds and diagonalizing the off-diagonal block by singular value decomposition. The fine-end bond row has rank $\le60K^3$ and squared Hilbert--Schmidt norm $\le60b_0^2(1.200001)^3/(6\cdot3.14^2)$ by offset normalization. Including adjoint, kinetic term, rounding and penalty gives $16K^3(2.145+2\cdot10^{-8})+94+240+1<236000$ in units of $\delta$.

Let $U_j$ be the product with the same centers and steps $e^{Z/N_c}$. We compare $M_j O M_j^\dagger$ to $\eta U_j O U_j^\dagger$, where
\[
 \eta=c_*^{2N_c}\ge1-\beta,\qquad
 \beta=m^{20}/N_c<10^{-283}.
\]
The $\mathrm R$ kinetic term retains its full rescaled coefficient. Since $1-c_*\le\beta/N_c$, Taylor's integral remainder bounds each step error against $c_*e^{Z/N_c}$ by $Z_*(\beta+Z_*/2)/N_c^2$. Telescope the products on both sides of $O$, retaining $\eta$. With an allowance of $10^{-740}\delta$ per density for further restriction, the error per center for both copies of three generations is bounded by
\begin{equation}
 6\delta\left[8\cdot10^{10}
 \frac{Z_*(\beta+Z_*/2)}{N_c}+10^{-740}\right]
 <6967\cdot10^{-698}.
 \label{eq:mat-attenuation}
\end{equation}

\paragraph{Deleting distant centers.}
We check that omitting the generators beyond $\Delta_H$ has negligible effect on each density. Changes in the pairing field act only on part of the spectrum. To estimate the spatial tails of the generator we can therefore give the other modes a convenient gap. Fix the active pattern so masks are scalars. In smooth rows at the given samples drop coarse modes and replace the uncoupled low $\mathrm L'$ block by $-s_{\rm w}$ with spin-singlet pairing $b_{\rm s}=.09e^{2.5-2.5/y}$ on all sixteen flavors for $y=1-25|l|^2>0$, zero otherwise. Angular generators are unchanged. The gap exceeds $.061$ by $.098^2(1-y)+b_{\rm s}^2>.061^2$ (opposite endpoints on 1000 equal intervals) and the kinetic bound above $.2$. Use $g=.060$.

Let $H(u)$ majorize positive-order axial derivatives of the one-body matrix divided by factorials. With $F=(1-H/g)^{-1}$ the resolvent series is bounded coefficientwise by $F/\sqrt{g^2+\omega^2}$. Freezing exterior labels inserts a matrix of norm $\le2$ or a tangent of norm $\le80$. The projector and its derivative have bounds $F,20F^2/g$. Varying the curvature takes at most six powers of $F$. Equation~\eqref{eq:mat-chord} up to the first changed insertion or discarded endpoint bounds the error per row at radius $r$ by
\[
 E(r)=\frac{10^{15}}{14}\min_{1\le j\le24}
 \frac{j!\,[u^j]F^6}{[18.99(r-4)]^j}.
\]

Use the coefficients, rank factors and radii of Sec.~\ref{sec:angular-checks}. Through order $p\ge128$, $H(1/(7.30p))<.03$ so $F^6$ sums to at most 64. At $r=p^2/2+4$ this gives the alternative bound $84p\,10^{40}(.285)^p$. Take differences of successive restrictions from $r_0=110$ through $p=32768$. For errors $E_i$ at radii $r_i$ take $I_0=10^9+E_0$, $I_i=E_{i-1}+E_i$ and $\lambda=10^{-5}$. Then $Z_\lambda=\sum_i(r_i/110)^6 I_i e^{2\lambda r_i}<1.143\cdot10^9$, with $E_{\rm last}<10^{-17600}$.

Iterating the commutator integral gives chains of overlapping supports with time weight $2^k/k!$ at order $k$. Consecutive radii $r_i,r_j$ allow at most $441^3(r_i r_j/110^2)^3$ next centers. For input radius $10^{16}$ (the bond's coarse end commutes), first contacts cost $10^{51}(r_i/110)^3$. Reaching an omitted center requires $2\sum r_i\ge\Delta_H-10^{16}$. Thus on even sides $m\le t\le10^{266}$ the relative error in either direction, even with rows suppressed, is at most
\begin{equation}
\begin{aligned}
 4t^3\,10^{-17600}
 &+2\cdot10^{51}e^{2\cdot441^3 Z_\lambda-\lambda(\Delta_H-10^{16})}\\
 &<10^{-15000},
\end{aligned}\label{eq:mat-delete}
\end{equation}
including terminal and Fourier errors.

\paragraph{Fermion number.}
To test number violation after averaging and truncation, take opposite $\mathrm L'$ singlet momenta $\pm(\pi,\pi,\pi)/(Kt_0)$ with opposite spin on side $t_0=10^{62}$. On active registers even the sampled smooth generator leaves them untouched. Commuting with one annihilator and anticommuting with the other isolates the invariant Majorana coefficient $\delta b_0$ up to sign. For a number-conserving Hamiltonian this double bracket would lower fermion number by two and have zero expectation in every number eigenstate. Errors including attenuation sum to $<4\cdot10^{187}\beta+10^{-400}<\delta b_0/2$. Relative displacements $\le2r_H$ lift uniquely since $4r_H<t_0,n$, so number breaking persists. Section~\ref{sec:anom-control} tests light fermion number separately.

\paragraph{The complete Hamiltonian.}
To gauge the physical theory use one copy per generation, $n>2M$ and no temporary mass. In Eq.~\eqref{eq:mat-hop} replace $e^{ik_i}$ by the shift defined by $(\mathsf T_i\psi)_j=[\rho U_{ji}]_{\mathcal R}\psi_{j+\hat\imath}$ on $\psi=\mathrm L_A,\mathrm R_A$, with reverse shift $\mathsf T_i^\dagger$. Each fermion boundary crossing gives a minus sign in both hops and densities.

In each $h_{j,A}$ transport all fields to $j$ with a common axis ordering $\pi$. Let $P^\pi_{j\leftarrow y}$ be the link product from $y$ to $j$ by shortest axial segments in this order. On fermions and registers in the radius-$r_H$ ball $B_j$ apply $\mathsf W_{j,\pi}=\prod_{y\in B_j}D_y(\rho P^\pi_{j\leftarrow y})$. Average the transported density over all six orderings to preserve cubic symmetry, giving
\begin{equation}
 \begin{aligned}
 \mathcal D_A[\rho U]={}&-\sum_{i=1}^3\mathrm L_A^\dagger\sigma_i F_{\rm kin}[\mathsf T_i]\mathrm L_A\\
 &+\sum_{i=1}^3\left(\mathrm L_A^\dagger d_1[\mathsf T_i]\mathrm R_A+\mathrm{H.c.}\right)\\
 &+\frac16\sum_j\sum_\pi\mathsf W_{j,\pi}^\dagger h_{j,A}\mathsf W_{j,\pi}.
 \end{aligned}
 \label{eq:mat-assembled}
\end{equation}
Under $P^\pi_{j\leftarrow y}\mapsto k_jP^\pi_{j\leftarrow y}k_y^{-1}$ the rotation at $y$ cancels that of the field. Global invariance of $h_{j,A}$ then cancels the common rotation at $j$. On the Gauss subspace~\eqref{eq:compact-gauss}, up to a constant,
\begin{equation}
 aH=-\frac12\sum_{\ell,f}e_f\Delta_{\ell f}
 +\sum_p V_G(U_p)+\sum_{A=1}^3\mathcal D_A[\rho U].
 \label{eq:mat-full}
\end{equation}
For $\mathrm{SU}(5)$, $\rho$ is the identity, $e_5=g_{05}^2/10$ and $V_G(U_p)=(1-\operatorname{Re}\operatorname{tr}U_p/5)/e_5$. For the subgroup $\rho$ is the inclusion and $V_G=\sum_{f=Y,2,3}V_f/e_f$ as in Sec.~\ref{sec:compact-a} and Eq.~\eqref{eq:sm-gauge}. Equation~\eqref{eq:compact-H} gives this Hamiltonian in box units with the energy subtractions for spectroscopy.

\subsection{Transferring a gap from the test torus}\label{sec:matter-f}

We first work at fixed flat links, where we can separate a small ball of light modes exactly in a comparison Hamiltonian. A small error per site can overwhelm the energy of one excitation on a large torus. We therefore bound the error per excited region. After undoing the preparation we separate the terms that excite the product vacuum. Section~\ref{sec:patch-b} bounds the energy of the remaining terms in two ways, by the cost of the first excitation and by the number of excited regions. Here we use the second bound to restore the omitted terms while retaining the first to high accuracy. We draw on the stability arguments of Refs.~\cite{Yarotsky,BHM,BH}. The analysis with dynamical links starts in Sec.~\ref{sec:patch-a}.

\paragraph{Gap at flat links.}
We connect a trial state $Tp$ to the vacuum of a joined matter Hamiltonian $H$ in lattice units. Use the finite, symmetry-averaged interaction of Eq.~\eqref{eq:mat-assembled} with all three generations, add the reflected copy and apply the protection and join of Sec.~\ref{sec:matter-c}. Use $(T,p)=(W,o)$ at identity links or $(W_{\rm s},o_{\rm s})$ from on-site singlets at any flat links (Sec.~\ref{sec:patch-c}). A defect at a site means that at least one local factor is outside its prescribed reference state, or pin, in $p$. Let $N_{\rm def}$ count such sites. For even terms $J_{y,r}(t)$ supported on maximum-norm balls of radius $r$ about $y$ use $\|J\|_{\alpha,L}=\sum_{r\ge0}e^{(r/L)^\alpha}\sup_{y,t}\|J_{y,r}(t)\|$. Count paths before periodizing with winding signs. For even $n>2M$ and $0\le u\le1$,
\begin{align}
 H(u)&=(1-u)T N_{\rm def}T^\dagger+u(H+V_{\rm pert}),\nonumber\\
 {\rm gap}\,H(u)&\ge(1-10^{-9}/4)\gamma
 \label{eq:mat-small}
\end{align}
with a unique vacuum for even Hermitian perturbations satisfying $\|V_{\rm pert}\|_{1/2,10^{300}}\le10^{-6600}$. Section~\ref{sec:patch-b} derives $\gamma=2\delta b_0\sqrt v/(1+v)$ and bounds the energy before restoring the coupling to excitations.

\paragraph{Locality of the preparations.}
To compare defect tests on different tori we first restrict both preparations to a common patch. In the chains of Sec.~\ref{sec:matter-e} put $m(r)=\max(1,r/R)$ at reference radius $R$. Overlapping balls of radii $r,s$ allow $(4R+1)^3m(r)^3m(s)^3$ next centers. For generator bounds $g_r$ time ordering gives rate $2(4R+1)^3\sum_r m(r)^6e^{w(r)}g_r$~\cite{LR,NSYF}, apart from initial overlap. Reaching distance $d$ requires $2\sum r\ge d$, gaining $e^{-w(d/2)}$ by subadditivity for $w(r)=2\lambda r$ or $.2(r/L)^\alpha$.

For $W_{\rm s}$ we start with on-site singlets, interpolate linearly to the unscaled joined matrix with identical pairing fields in both copies, then vary the field on copy two alone (Sec.~\ref{sec:patch-c}). We call the linear interpolation the cone. Use the preparation Fourier rule and sign series of Sec.~\ref{sec:matter-d} through order $14\cdot10^{13}$. Keep the full cone from the singlet pin matrix $A_0$. In later steps project the approximated moving generators onto the primed modes and holes of copy two as in Sec.~\ref{sec:matter-d}. Thus only the cone acts on coarse modes even after truncation. On the varying sector $iD_{\rm c}A_0$, with $D_{\rm c}$ the copy sign, anticommutes with both endpoints and exchanges spectral projectors, so cone curvature vanishes. At gap $.00195$ take $b=9\cdot10^{-9}$ in the sign tail, giving $e^{-1259000}$, hence $e^{-1150000}$ per center including Fourier errors at radius $<2\cdot10^{30}$. Use this also for local restrictions of $B$, keeping exact $B$ globally and the original masks and order for $\widehat V$.

On operators preserving active projectors, either preparation or relative rotation in either direction requires only a collar
\begin{equation}
 D_f=4.2\cdot10^{43},\qquad\text{relative error}<10^{-200000}.
 \label{eq:mat-prep-local}
\end{equation}
Keep centers at least $2\cdot10^{30}$ inside the boundary. Compare restrictions through radius $10^{312}$ for input radii through $10^{256}$. Below $10^{37}$ use total radius $D_f$. Fix active patterns so masks are scalars. Gauge away flat links on each row's support.

For spatial tails, weight axial momentum derivatives on the coarse lattice by $w^j/j!$ for $1\le j\le p'$, $p'\ge120$, $w=1/(500p')$. Their norm sum for the smooth matrix is $<30w$. A step argument varies by $a\le309w$. Since $\sum_{j=2}^{p'}(2ja/2.718)^j<.013a$ (split at 20 then use $2p'a/2.718<.455$), the quotient estimate with denominator $.27$ and first derivatives $.55,2.1$ gives $2.2a$. Allow $4w$ for integrated coarse terms and $2w$ each for bond and join. Cutoff arguments for $s_*,z$ and singlet mass contribute $8.3,2.7,13.4$ times $w/19$, frozen polar terms $3w/19$ each. Thus $100w/19$ suffices before folding, plus $4w$ for phases. Cone speed is at most $17+30w$.

The resolvent bounds grow by a factor $(1-30w/.00195)^{-1}<1.35$. With chord $\ge.999(r-4)$, the row estimate of Sec.~\ref{sec:matter-e} gives error $E=10^{30}\,3p'(.37)^{p'}$ at $r=500(p')^2+8$, covering six majorants, rank $2\cdot10^6$, speed $40$, trace and 28 intervals. Index $r_i,E_i$ by $p'=120\cdot2^i$, $0\le i\le12$. Use $R=r_0$, $\lambda=8\cdot10^{-10}$. For four preparations of three generations allow $3\cdot10^{11}$, using rank times integrated speed over twice the gap ($17$ on the cone, $4+1+16$ for $B$) and $10^9$ per moving step. Adding $100E_0$ then $200E_{i-1}$ per increment gives rate divided by $\lambda$ below $1.86\cdot10^{43}$. Then $E_{12}<10^{-212000}$ covers all centers, proving Eq.~\eqref{eq:mat-prep-local} also for odd inputs and subintervals.

Inside this patch at identity links on sides through $10^{266}$, fixed patterns and input radius $\le10^{35}$, both preparations obey
\begin{equation}
 \begin{array}{c|cc}
 \text{added radius}&23\cdot10^{21}&2\cdot10^{34}\\
 \text{relative error}&10^{-1500}&10^{-11000}
 \end{array}
 \label{eq:mat-prep-short}
\end{equation}
Complete low modes by Sec.~\ref{sec:matter-e}, pin coarse modes for cone gap $.060$ and restore homogeneous modes by Sec.~\ref{sec:matter-d}. Use Eq.~\eqref{eq:mat-delete} through order $5000$ at $\lambda=.0002$, or $32768$ at $10^{-5}$. Multiply low-order errors by 14 for the 28-interval trial. Cone speed satisfies $17+H(w)\le40(1-H(w)/.060)^{-1}$ coefficientwise. Starting at $10^9,22\cdot10^9$ per generation gives weighted sums below $1.143\cdot10^9,24349761967$ respectively (singlet first error $354014027$, increments below $990211634$). Thus $10^{21},21\cdot10^{21}$ suffice at first precision and $10^{34}$ at second even with $10^{810}$ terminal contacts. Generations restrict independently.

For homogeneous factors take $p'=16384,57344$. Cut the ordered one-body series of integrated norm $\le10^5$ at degree $10^6$, costing $2(.272)^{10^6}$ and adding $3\cdot10^{20}$ per factor. Allow $10^8$ times volume twice, for summing row errors and removing exterior Majoranas by graded commutation. Normalized traces at most double errors. Restoring masks adds $2r_*$ per ordinary rotation. On all patterns a one-site test between trials fits $D_r=3\cdot10^{28}$ at first precision and a radius-$10^{34}$ row fits $D=10^{35}$ at second.

\paragraph{Localizing the vacuum error.}
We test each trial against the other's local vacuum. On sides $z=10^{60},10^{62}$ change basis by $W^\dagger g^{-1}T$ for each symmetry $g$, or by its inverse. By Eqs.~\eqref{eq:ang-align}--\eqref{eq:ang-radius} and the proof of Eq.~\eqref{eq:ang-price}, the defect count on the transformed product has norm $Y\le Y_z(3x(z),1)$ and mean $\le3x(z)Y$. Period two gives eight site classes. Each normalized ordinary annihilator or register test on $p$ therefore has amplitude $\le\sqrt{24x(z)Y/z^3}<10^{-278}$ including restriction errors. In reverse, locality gives this bound on the trial defect projection even with $o$ pinned only within $D_r$.

We next isolate the short-range terms whose action on the product can be read off from a single large torus. Split $T^\dagger HT$ into $H_0+H_1$ up to a constant, centering both parts in $p$. For $H_0$ keep bare rows through $10^{34}$, restrict $T$ at $D_f$ and take the normalized trace outside radius $D$ per center. On the reference torus of side $z=10^{62}$ at identity links compare $H_0$ with the symmetry average of $T^\dagger gH_*g^{-1}T$, written as positive excitation energies with fields restricted to $D_f$ (Sec.~\ref{sec:patch-b}). The operator norm of the difference modulo a scalar is bounded by
\[
 z^3\big[120\cdot237001\delta\beta+10^{-580}\big]
 < E_*=8484\cdot10^{-132}.
\]
The first term allows for removing the attenuation in both copies of all three generations, using the row bounds of Eq.~\eqref{eq:mat-strength}. The second covers Eqs.~\eqref{eq:mat-attenuation} and~\eqref{eq:mat-delete}, Fourier errors and localization. We use $E_*$ for the operator comparison in Sec.~\ref{sec:patch-b}.

For the much smaller coupling to excitations we keep the attenuation common to all rotated terms. Restore the omitted centers by Eq.~\eqref{eq:mat-delete} and use the smooth symbols as in Sec.~\ref{sec:matter-d}. Write $H_{\rm c}$ for the Fock lift of the coarse block of $\mathcal A^\delta$ on all $\mathrm L$ and on $\mathrm R$ above $|k|=1.2$, including the join and Wilson mixing. Let $K_{\rm R}$ be the unscaled $\mathrm R$ kinetic energy at $|k|\le1.2$. Before symmetry averaging and changing to trial coordinates, the attenuated sum in this comparison is
\[
 \eta H_*+(1-\eta)(H_{\rm c}+\delta K_{\rm R}).
\]
Indeed the terms outside the local rotations sum to $H_{\rm c}+\delta K_{\rm R}$ and commute with $\widehat V$. For each symmetry $g$ both smooth preparations have the same vacuum on the modes of $H_{\rm c}$. Projecting off the trial state thus leaves only the fluctuation of $K_{\rm R}$ from the second term. With $1-\eta\le\beta$ this gives the $5\beta\delta$ allowance in Eq.~\eqref{eq:ang-price}. For the first term the input after undoing the rotation is $\widehat V^\dagger g^{-1}Tp$. Its component parallel to the uniform fermion vacuum can still carry rotor excitations. Hence $x_{\rm f}(z)$ in Eq.~\eqref{eq:ang-align} improves only the fermion contribution in Eq.~\eqref{eq:ang-price}, while the register contribution still uses $x(z)$.

Let $P_+=1-|p\rangle\langle p|$ and resolve $P_+H_0p$ into vectors $v_S$ with exact nonempty defect set $S$. All sources for the same $S$ act on the same product and their amplitudes are added before taking norms. Assign equal shares of the squared norm to its defective sites. Then
\[
 \begin{gathered}
 z_i=\sum_{S\ni i}\frac{\|v_S\|^2}{|S|},\\
 \sum_i z_i=\sum_{S\ne\varnothing}\|v_S\|^2
 =\|P_+H_0p\|^2\le z^3 a_0^2.
 \end{gathered}
\]
The equality uses orthogonality of distinct defect sets. Equation~\eqref{eq:ang-price} gives $a_0=593\cdot10^{-302}+10^{-9000}$ including density errors, with $10^{-9000}$ allowing for the short-range restriction. On this common input it also gives the same bound with $a_{\rm f}=316\cdot10^{-302}+10^{-9000}$ in place of $a_0$.

All sources at $i$ lift within $D_f+3D$ in one flat frame, moving seams by site parities. The singlet trial is covariant and averaging absorbs constant frame changes. Thus $z_i$ repeats with period two. Its mean on every cube of even side equals the mean over the eight site classes on the reference torus, so $z_i\le8a_0^2$ and the mean is at most $a_0^2$. The same holds with $a_{\rm f}$.

To represent this coupling by local operators, assign $v_S/|S|$ to each site of $S$, grouping by distance to its farthest defect. Suppress the exterior pin factors of each resulting vector $v$ on its ball $B$ and form $|v\rangle\langle p_B|+\mathrm{h.c.}$ with local product $p_B$. Their sum $J_0$ satisfies $J_0p=H_0p$. The bras can differ between radii. Summing the norms over at most $2D+1$ radii by Cauchy--Schwarz costs at most $\sqrt{(2D+1)z_i}<10^{20}a_0$ per center. Repeat termwise for $H_1$ to get $J_1$. Thus $T^\dagger HT=C+J_0+J_1$ up to constants, with $Cp=0$.

\paragraph{Range of the remainder.}
To estimate $H_1$ we bound physical or joined $H$ and the trial generator $G_T$ rescaled to unit time,
\begin{equation}
 \|H\|_{1/2,10^{30}}<10^{50},\quad
 \|G_T\|_{1/2,10^{31}}<10^{20}.
 \label{eq:mat-moment}
\end{equation}
Use Eq.~\eqref{eq:mat-strength} and the Fourier estimates of Secs.~\ref{sec:matter-b} and \ref{sec:matter-c} for each path. Step coefficients $308,14000$ give $20e^{-\sqrt{r/10^9}}$ per join displacement. Grouping by initial orbital gives row norm below $10^{12}$ by Parseval and tail below $10^{-10^6}$ beyond $10^{34}$. For $B$ use the symbol norm through $10^{20}$, then the coarse derivative estimate at $p'=\lfloor\sqrt{r/10^6}\rfloor$. Other trial rows fit within $2\cdot10^{30}$.

At $R=L=10^{31}$ the propagation rate is below $10^{132}$. Split radius $10^{312}j^2$, $j\ge1$, equally between input and evolution, using $10^{318}j^2$ for $V_{\rm pert}$ even if it changes active patterns. Errors relative to input bounds are below $10^{-20000j}$. Compare the first restriction to $H_0$ by Eqs.~\eqref{eq:mat-prep-local} and \eqref{eq:mat-prep-short}. Successive differences give $\|H_1\|_{1/2,10^{320}}<10^{-10950}$ and $\|J_1\|_{1/2,10^{324}}<10^{-9000}$. Increasing the length absorbs $(2r+1)^4$ sites and radii at cost $<10^{1320}$. Likewise $V'=T^\dagger V_{\rm pert}T$ has norm below $10^{-6595}$ at $(1/2,10^{324})$.

\paragraph{Comparison on overlapping cubes.}
We want to charge a local error only to regions containing an excitation. Let $F(I)=1-|p_I\rangle\langle p_I|$ detect any defect in $I$. In these defect estimates $X=L_p^{-3}\sum_U F(U)$ denotes the normalized count of occupied cubes of side $L_p=10^{37}$ over all translations. One isolated defect contributes one irrespective of the cube size. Nearby defects share many of the same cubes. Then $P_+\le X\le N_{\rm def}\le L_p^3X$. Summing $F$ over side-$d$ cubes gives at most $(d+L_p+1)^3X$ by choosing one defect per occupied box and averaging over the $L_p^3$ cubes containing it.

If a centered sum annihilates $p$, we can arrange this term by term. Divide each axis into intervals of lengths $a$ to $2a$ and order the blocks. Enlarge the first block meeting $S$ by $a\max(2,\lceil\operatorname{diam}S/a\rceil)$, using the whole torus if $n\le4a$. From each term subtract its mean and its transitions from the pin to $S$ and back, using the pin on this enlargement. The common bra ensures cancellation for each $S$. For radius $r\le a$ each enlargement contains the source ball. On that ball all the creation terms require the same initial pin and their outputs have distinct defect sets. The extra pin projections outside the ball have norm one. Thus the creation terms plus adjoints cost at most the original norm, giving factor three with centering and radius $5a$. Otherwise grouping by block and enlargement gives factor $1000(1+r/a)^4$ and radius $20(r+a)$. Each term now annihilates its local pin, bounding its absolute form by its norm times $F$ there. At $a=L_p$, $H_1-J_1$ costs below $10^{-6000}X$.

Section~\ref{sec:patch-b} gives both $C\ge.9\gamma X$ and $C\ge(1-10^{-9}/8)\gamma P_++10^{-73}X$ [Eq.~\eqref{eq:mat-start}]. To reduce the creation amplitude per center, distribute each site's share over the $d^3$ translated cubes $U$ of even side $d$ containing it. With $w_{US}=|S\cap U|/|S|$ define
\[
 \begin{gathered}
 v_U=d^{-3}\sum_S w_{US}v_S,\\
 \|v_U\|^2=d^{-6}\sum_S w_{US}^2\|v_S\|^2
 \le d^{-6}\sum_{i\in U}z_i\le a_0^2d^{-3}.
 \end{gathered}
\]
Here $w_{US}^2\le w_{US}$. Every contributing $S$ lies in $U^+$, the cube enlarged by $2D$ on each face, since it meets $U$ and has diameter at most $2D$. Use one common input on this support,
\[
 J[d]=\sum_U J_U,\qquad
 J_U=|v_U\rangle\langle p_{U^+}|+\mathrm{h.c.}
\]
The output has a defect in $U$, so $\|J_U\|=\|v_U\|$. Also $\sum_U w_{US}=d^3$ gives $J[d]p=J_0p$. At $d_0=10^{42}$ block cancellation with $a=2d_0$ therefore bounds $J[d_0]-J_0$ by $10^{-130}X$. Cauchy--Schwarz and the cube count give
\[
 |\langle J[d_0]+J_1\rangle|
 \le (2.0001a_0+2\cdot10^{-8944}) n^{3/2}\sqrt{\langle X\rangle}.
\]
For $J_1$ use $N_{\rm def}\le10^{111}X$. For $n\le5\cdot10^{145}$ the bound is below $10^{-80}\langle X\rangle$ on $p^\perp$. The trial expectation, min--max and $\|V'\|\le n^310^{-6600}$ prove Eq.~\eqref{eq:mat-small} there.

On larger tori the factor $n^{3/2}$ in this estimate is too large. We spread the creation amplitude over more centers by increasing the size of the cubes. Multiply $d$ by $101$, then by $5$ and $2$ each 95 times to reach $b=10.1\cdot10^{138}$. At each factor $l$, tile a cube of side $ld$ by $l^3$ cubes of side $d$. Its operator is the average of the smaller operators with the remaining sites of the enlarged cube pinned. Dropping these extra projections restores $J[d]$ upon translation. The difference requires a defect in the enlarged cube on both sides. Summing $a_0d^{-3/2}(ld+4D+L_p+2)^3 X$ over steps costs below $10^{-89}X$.

Only at the final size do we need the stronger fermion estimate. Since all the short terms in $J_U$ use the same pin bra, the squared norm estimate for $v_U$ with $a_{\rm f}$ gives
\[
 \|J_U\|\le a_{\rm f}b^{-3/2}<0.985\cdot10^{-508}<j_*=10^{-508}.
\]
This uses Eq.~\eqref{eq:ang-price} on the summed vacuum column. The bound on the operator follows from its explicit action between the pin and the orthogonal output. For $H_1$ assign each defect set to the least enlargement $2D\cdot2^i$, $i\ge0$, covering its diameter, with a common pin bra for each cube and enlargement. This $J_1[b]$ retains the $J_1$ bound by $(b+2r+2)^3$ cubes of weight $\le b^{-3}$, $2+\log_2(1+2r)$ classes and radius $\le b+2D+4r$ per source. Cancellation again costs below $10^{-6000}X$.

\paragraph{Restoring the remainder and perturbation.}
To follow the vacuum, fix $u$ and set $p_0=1-u$, $J=J[b]+J_1[b]$ and
\[
 K_s=p_0N_{\rm def}+u[H_0+H_1-(1-s)J+sV'] .
\]
At $s=0$ the vacuum is $p$ with loss $<10^{-85}X$ in the matter bound. At $s=1$ we recover $T^\dagger H(u)T$ up to constants. While the gap exceeds $\nu=\max(10^{-49},p_0/10)$, quasiadiabatic continuation~\cite{HW,Osborne,BMNS} separates vacuum transitions from energy shifts. We use the filter
\[
 \varphi(t)=\frac{\sin(t/2)}{\pi t}
 \prod_{j\ge1}\operatorname{sinc}(t/(4j^2)),\quad w'=\delta_0-\varphi
\]
with $\delta_0$ the Dirac distribution, $w(-\infty)=0$ and $\operatorname{sinc}x=\sin(x)/x$. The Fourier transform of $\varphi$ convolves the indicator of $[-1/2,1/2]$ with uniforms of total half-width $\pi^2/24<1/2$. Thus it equals one near zero and vanishes outside $(-1,1)$. Factors through $\sqrt{|t|}/4$ give $|\varphi|\le4e^{-.3\sqrt{|t|}}$, hence $|w|\le10^4e^{-.1\sqrt{|t|}}$. With $\alpha_t(O)=e^{itK_s}Oe^{-itK_s}$ and dots denoting $s$ derivatives, integration by parts gives
\[
 \begin{aligned}
 F_s&=i\int w(\nu t)\alpha_t(\dot K_s)\,dt,\\
 Y_s&=\dot K_s+[K_s,F_s]=\int\nu\varphi(\nu t)\alpha_t(\dot K_s)\,dt .
 \end{aligned}
\]
In the energy basis $Y_s$ multiplies each entry of $\dot K_s$ by $\widehat\varphi$ at the energy difference divided by $\nu$. Thus $Y_s$ cannot excite the vacuum and $\dot U_s=F_sU_s$, $U_0=1$, transports it. The kernels have absolute integrals below $10^{56},2$ (split the second at rescaled times 2 and 4, using the first sinc thereafter), with tails below $10^{-9500}$ after $\tau=10^{11}/\nu$.

\paragraph{Locality on the time scale of the gap.}
We need the filtered operators to remain local for a time of order the inverse gap. The time cutoff $\tau$ separates the main part of the filter from its tails. We now bound the spatial radius needed up to that time. Counting the range of the trial rotation at every hop would give too large a velocity, so we undo the trial during propagation and treat free hopping separately. First evolve $uJ[b]$ termwise through $\tau$, omitting $H_1,J_1[b],V'$. The next paragraph on summing the tails bounds the cost of these omissions. In this short evolution we reduce the radius from $10^{550}$ to $A=2\cdot10^{142}$ with relative error $<10^{-9800}$. Compare first on radius $10^{256}$ (or the whole torus if smaller), keeping bare rows through $10^{34}$ conjugated by the trial on this ball and pins and assignments through $10^{251}$. After undoing the trial, restrict transported pins and assignments with added $10^{59}$ by Eq.~\eqref{eq:mat-prep-local}. Approximate pins at radius $10^{27}/2$ within $10^{-1490}$ by Eq.~\eqref{eq:mat-prep-short} including masks, retaining the difference separately.

On unit time slices use the interaction picture of free hops through $10^{16}$, with one-body norm $<1001$ by the symbol bound and restriction on one leg. We retain the free hops longer than $10^{16}$ and up to $10^{34}$ in the insertion expansion below. Their strength is $<10^{-1200}$ per center. Walks through degree $200000$ add radius $2\cdot10^{21}$ with tail below $2(.014)^{200000}$. Hence free evolution localizes to $10^{-330000}$ even summing Majorana errors over the ball. Densities $h_j$ and approximate pins now have radius $R=10^{27}$ and strength below $9\cdot10^{-38}+10p_0$ by Eq.~\eqref{eq:mat-strength}. At $\lambda=1/R$ the rate is below $10^{47}+10^{86}p_0$, so radius growth $10^{75}+10^{114}p_0$ per slice suffices. Since $p_0\tau\le10^{12}$ total growth fits $10^{136}$ with relative error below $10^{-30000}$.

Remaining terms, including assignments and pin differences, cost $2j_*$ per center with diameter below $1.1\cdot10^{139}$. Expand to 780 insertions between short evolutions. Retained terms fit $A/2$ since $782(1.1\cdot10^{139}+10^{136})<A/2$. Each insertion costs $h=4j_*\tau(5A)^3<10^{-17}$. Time ordering gives $10^{1200}h^{780}/780!<10^{-13500}$, allowing the volume factor also at first localization failure followed by exact unitaries. Both evolutions share this expansion. Returning through the trial, rows within $10^{250}$ differ by below $10^{-10950}$ each. Exterior rows commute with the approximation after their own trial restriction. Duhamel's formula gives $10^{798+90-10950}+10^{1650+90-13500}$, proving the claim. Short parts of $F_s,Y_s$ have strengths $f=10^{56}j_*$ and $y=2j_*$.

\paragraph{Summing the tails.}
We must control the long-time filter tails per excited cube. We first restrict the evolution to radius $10^{550}l^4$ through time $10^{87}l^2$, $l\ge1$. On slices of length $10^{-110}$ use the interaction picture of $p_0N_{\rm def}+uH_0$. Restrict the evolved $J[b]$ and tails to $10^{150}j^2,10^{326}j^2$ respectively. Half the distance gains $e^{-7j}$ on the input. The remainder suffices since at $\lambda=10^{-36}$ and range $D$ the integrated rate is $<10^{15}$. Differences give strengths $10^2j_*,10^{-6588}$ at lengths $R=10^{152},L=10^{328}$ with exponent $1/2$. Thus the integrated rate is below $10^{390}(10^2j_*+10^{-6588+6(328-152)})<10^{-90}$ using $\sup_{x\ge0}(1+x)^6e^{-.8x^\alpha}<10^{40}$ for $\alpha=1/2,1/4$. Enlargement $10^{348}l^2$ per evolution per slice gives decay exponent above $10^9l$. Restoring long terms on the first restriction costs $10^{56-6590}[1+2j_*10^{87}(3\cdot10^{550})^3]$. Hence filter tails cost below $10^{-5280}$ at $(1/4,10^{555})$.

For $\partial_s(U_s^\dagger K_sU_s)=U_s^\dagger Y_sU_s$ repeat with $R=A,L=10^{555}$ and restrictions $10^{603}l^4$. The rate is below $2(4A+1)^3[3f+10^{40-5280}(L/A)^6]<10^{-20}$. Restoring tails costs $10^{-5280}[1+20j_*(3\cdot10^{606})^3]$ on the first restriction, giving below $10^{-3960}$ at $(1/4,10^{606})$. For the short parts, order $k$ costs $y\rho^k$ on radius $(2k+1)A$, $\rho=2(4A+1)^3f<10^{-21}$, since each insertion can meet any earlier ball, canceling the factorial.

Since $U_s$ transports the vacuum, $p$ stays an eigenvector of $U_s^\dagger K_s U_s$. Subtracting the derivative of the vacuum energy therefore gives a derivative that annihilates $p$. Apply block cancellation to the entire sum at $a=A$. Order zero costs $3(10A+L_p+2)^3y$ per $X$. Higher orders cost at most
$\sum_{k\ge1}10^3(2k+2)^4[81(k+1)A]^3y\rho^k$
and tails below $10^{-3960+1818+100}(10^{606}/A)^4$. The loss $<10^{-74}X$ fits within $(p_0/2+u\,10^{-73})X$ from the pin and the bound on $C$. Integration thus excludes a first loss of gap $\nu$, proving Eq.~\eqref{eq:mat-small}. At $u=1$ on large tori, conjugating back by $TU_1$ leaves $10^{-185}N_{\rm def}$ above ground as $N_{\rm def}\le10^{111}X$. For $n\le5\cdot10^{145}$ uniqueness along $H(u)$ allows one even rotation of generator norm $\le\pi$, retaining $10^{-485}N_{\rm def}$ since $N_{\rm def}\le n^3$. At identity links without perturbation, uniform tails and convergence at fixed radii and times give local limits for the preparation and inverse.

In the uncorrected trial basis the joined vacuum $\Omega$ at $V'=0$ satisfies on every side
\begin{equation}
 d_{\rm occ}=n^{-3/2}\|\sqrt X T^\dagger\Omega\|<10^{-254}.
 \label{eq:mat-occ}
\end{equation}
Comparison to the trial at $d_0$ gives $.85\gamma d_{\rm occ}\le2.0001a_0+2\cdot10^{-8944}$. In a constant flat frame period two bounds the amplitude off the pin on radius $r$ by $(2r+L_p+2)^{3/2}d_{\rm occ}$ using an enclosing even cube.

\paragraph{Removing the join at flat links.}
To separate the light modes, diagonalize the commuting holonomies. Divide their traceless logarithms by $n$ to obtain constant links. Transport protection and join hops before periodizing, with winding signs and the six axis orders of Sec.~\ref{sec:compact-a}. Link eigenphases shift momenta. Free protected modes through shifted magnitude $3/64$ contain the entire join. The complement separates by copy, so degeneracy or lower excitations in either factor would persist in the joined system. Discard the join and reflection. Restoring physical hopping costs $<10^6n^4e^{-M}$ in box units by Sec.~\ref{sec:matter-c}, negligible on the finite sequence. For the volume-independent result we use the local comparison of Sec.~\ref{sec:patch-c} and the band argument of Sec.~\ref{sec:patch-e}. In infinite volume Sec.~\ref{sec:gs} shrinks the protected region in steps.

\SupplementSection{The threshold for mirror excitations}{sec:patch}

A single mirror excitation in a plane wave has probability $1/n^3$ per site. To exclude it we need a test on the whole state. We first bound the energy of a local excitation at fixed links (Secs.~\ref{sec:patch-b}--C). With dynamical links, removing it can leave unscreened charge and disturb the electric field. Controlling both costs bounds the threshold from below (Secs.~\ref{sec:patch-d}--E). In $\mathrm{SU}(5)$ a singlet containing a mirror gives the upper bound (Sec.~\ref{sec:patch-probe}).

\subsection{Mirror exclusion in the physical Hilbert space}\label{sec:patch-a}

Virtual pairs can dress even the vacuum. We remove this dressing by a single change of basis that barely affects local measurements. At fixed links the mirrors must then occupy a common vacuum throughout the low-energy band, including superpositions entangled with the gauge field.

\paragraph{Parameters and energy threshold.}
We measure excitation energies in lattice units from the physical minimum $E_0$ of $aH$ in Eq.~\eqref{eq:mat-full}. In $\mathrm{SU}(5)$ both bounds hold for every even $n>2M$ at any fixed $0<g_0\le10^{-424}$. Here $M$ bounds the hopping range. In the metric of Sec.~\ref{sec:compact-a} the link and plaquette energies are $-e\Delta_{\ell5}/2$ and $bq_p^2/10$, with $e=g_0^2/10$, $b=1/e$ and $q_p=\|1-U_p\|_{\rm F}$ the Frobenius distance in the $\mathbf5$. For the Standard Model subgroup we prove the lower bound on the eleven lattices of Sec.~\ref{sec:compact-b} at their prescribed couplings.

Minimizing the ideal mirror dispersion over continuous momenta fixes the reference energy $\gamma$. For mixing $b_0$, unscaled speeds $1,v$ of $\mathrm R,\mathrm L'$ and slowdown $\delta$, we take
\begin{align}
 v&=0.19,\quad u_\pm=(1\pm v)/2,\quad b_0=0.218,\nonumber\\
 \delta&=62204\times10^{-48},\quad
 \gamma=\delta b_0\sqrt v/u_+,\quad \epsilon=0.005 .
 \label{eq:band-threshold}
\end{align}
Thus $\gamma=aE_{\rm mir}\simeq9.93424\times10^{-45}$ is independent of volume and coupling. We allow a relative loss $\epsilon$ in the lower bound.

\paragraph{One change of basis for the entire band.}
Let $\Pi_{\le w}$ project onto physical states with $aH-E_0$ in $[0,w]$. We construct a unitary $\mathcal U_{\rm dec}$ on the full Hilbert space commuting with fermion parity, translations and gauge transformations such that
\begin{equation}
 \mathcal U_{\rm dec}\,{\rm ran}\,\Pi_{\le(1-\epsilon)\gamma}
 \ \subset\ \mathcal Y .
 \label{eq:band-exclusion}
\end{equation}
A wave function belongs to $\mathcal Y$ if it satisfies two conditions.
\begin{enumerate}
\item It vanishes unless $q_p<t_\infty$ for every plaquette. We call such configurations admissible. This curvature cutoff applies only after the change of basis. As in Sec.~\ref{sec:patch-e}, write $\xi=x$ on the sequence of Sec.~\ref{sec:compact-b} and $\xi=g_0$ otherwise. We take
\[
 t_\infty=\begin{cases}
 10^{50}\xi & n<10^{61},\\
 10^{14}\xi & 10^{61}\le n<10^{174},\\
 10^{-362} & n\ge10^{174}.
 \end{cases}
\]
\item At almost every admissible $U$ it factors into an arbitrary state of the long-wavelength $\mathrm L$ modes and a fixed vacuum of the remaining matter. We define this vacuum using a comparison Hamiltonian $H_{\rm m,*}[U]$ in which the sectors decouple. Where the second sector has a degenerate ground state the wave function must vanish.
\end{enumerate}
We call the retained modes of each generation the \emph{patch}. At identity links it is the ball $|k|\le r_\infty=3.6/256$. At admissible $U$ it comprises modes of a gauge-covariant one-particle unitary $Q$ with principal eigenphases $|\theta|\le r_\infty$. Section~\ref{sec:patch-c} constructs $Q$ and $H_{\rm m,*}[U]$.

Even when the patch rank varies with $U$, $\mathcal Y$ is closed. The patch projector is measurable. At each rank, orthogonalizing the first independent columns of this projector and its complement gives measurable bases. On the remaining matter take the zero-temperature limit of the normalized Gibbs operator. Retaining this measurable limit where it has rank one, tensoring with the patch identity and extending by zero gives the projector onto $\mathcal Y$. We differentiate only smooth preparations and tests, never the sharp patch projector.

To bound changes in local measurements, group each site and its three outgoing links into a cell. Generate the change of basis from the identity by $\dot{\mathcal U}(t)=[\sum_Z G_Z(t)]\mathcal U(t)$ with skew-adjoint terms supported on sets $Z$ of cells. We use the integrated strength
\[
 \eta_\alpha=\int dt\,\sup_y\sum_{Z\ni y}
  (1+\operatorname{diam}Z)^\alpha\|G_Z(t)\|
\]
with diameters in lattice steps. For a parity-even operator $O$ with $\|O\|\le1$ on $s$ cells, only terms meeting its support contribute to the commutator. Hence
$\Delta(O)=\|\mathcal U_{\rm dec}^\dagger O\mathcal U_{\rm dec}-O\|\le2s\eta_0$.
We require $\eta_{.02}\le.01$ and $\Delta(O)\le2s\cdot6.6\times10^{-7}$. We also require $\Delta(O)\le11\times10^{-6}$ for any such $O$ in a cube of radius $10^{105}$ or the whole lattice if smaller. This covers the singlet probe. On the finite sequence our construction gives the stronger estimates $\eta_1<10^{-20}$ and $\Delta(O)<10^{-69}$.

The \emph{mirror threshold} is the supremum of $w$ for which one unitary with these symmetries and locality bounds maps $\operatorname{ran}\Pi_{\le w}$ into $\mathcal Y$. Equation~\eqref{eq:band-exclusion} bounds it below by $0.995\gamma$. The retained fields could still form additional light bound states. Sections~\ref{sec:band}, \ref{sec:spin} and~\ref{sec:sm} test the spectrum separately.

In $\mathrm{SU}(5)$ the singlet probe~\eqref{eq:band-probe} creates a mirror and a light hole. Its spectral weight rules out rotating the entire peak into $\mathcal Y$. The first two energy windows in Eq.~\eqref{eq:band-peak}, for $n<10^{61}$, are centered at $\gamma$ plus the free hole energy. For $n\ge10^{61}$ the width about $\gamma$ covers the energy spread of the localized hole. The upper edges bound the threshold by $1.328313\gamma$ in general and by $1.002\gamma$ for $n\ge10^{61}$.

\subsection{The first excitation of the joined matter at flat links}\label{sec:patch-b}

At flat links we need two bounds on the same energy. To locate the threshold we can afford to lose at most $\epsilon\gamma$ in the lower bound for a single excitation. To remove excitations locally we also need a contribution growing with the number of excited regions to pay for boundary errors.

\paragraph{The minimum of the mirror dispersion.}
We temporarily gap $\mathrm L$ by joining it to its reflection as in Sec.~\ref{sec:matter-c}. This leaves the mirror dispersion near zero momentum unchanged. At identity links and a uniform pairing field the smooth, unscaled charged $(\mathrm R,\mathrm L')$ block is
\[
 D(k)=\begin{pmatrix}
  \boldsymbol\sigma\cdot k & b_0\\
  b_0&-v\boldsymbol\sigma\cdot k
 \end{pmatrix},\qquad |k|\le0.72 .
\]
For $r=|k|>0$ the sector of helicity $\lambda/2$, $\lambda=\pm1$, has energies $\lambda u_-r\pm\sqrt{b_0^2+u_+^2r^2}$. The smaller absolute value, rescaled by $\delta$, gives
\begin{equation}
 aE_{\rm low}(k)=\delta\left(\sqrt{b_0^2+u_+^2|k|^2}-u_-|k|\right).
 \label{eq:band-low-branch}
\end{equation}
The unequal speeds give a negative slope at the origin. Setting the radial derivative to zero and using $u_+^2-u_-^2=v$ gives the minimizing sphere of radius
\[
 k_{\rm mir}=\frac{u_-b_0}{u_+\sqrt v}\simeq0.34042,\qquad
 aE_{\rm low}(k_{\rm mir})=\gamma .
\]
The antiperiodic momenta need not hit this sphere. The lower bound $\gamma$ still holds.

\paragraph{Competing excitations.}
The gap persists as the mixing turns off. For $.72\le r\le.88$, $b(k)\ge.8b_0$ by evaluating the switch at $(.88^2-.72^2)/(1.2^2-.72^2)$. With $c=1.027\gamma/\delta$, $u_+^2r^2+(.8b_0)^2-(c+u_-r)^2$ is positive at $.72$ and increases since $vr>cu_-$. From $.88$ to $1.2$ even zero mixing gives $vr>c$.

The other auxiliary energies before rescaling exceed $\gamma/\delta\simeq.1597042$. Section~\ref{sec:matter-c} gives lower bounds $1.2v$ for uncoupled linear charged modes, $b_0$ for the linear singlet sector, $.160197$ in the fine kinetic transition and $.164$ in the sector sensitive to the pairing field. Beyond $r=1.2$ coarse energies exceed $.225$ and retain at least the fraction $\delta$ (Sec.~\ref{sec:matter-e}). Below this radius joined $\mathrm L$ modes cost at least $1/512$ without slowdown. A register excitation costs $\delta$. Since conjugation by $\widehat V$ preserves energies, Eq.~\eqref{eq:mat-parent} has a unique vacuum and gap $\ge\gamma$.

\paragraph{Symmetry averaging and the finite interaction.}
The overlap with the trial vacuum can deteriorate with volume. Instead we bound the probability of finding a defect locally by counting nearby excitations in each symmetry image of the ideal model. We use either preparation $T$ of Sec.~\ref{sec:matter-f} at identity links and the singlet preparation for commuting twists. In trial coordinates we first remove the terms $J_0+J_1$ coupling the product $p$ to excitations, leaving $C$ with $Cp=0$. We call the prescribed reference state of a local factor its \emph{pin}. Let $F(I)$ detect any departure from the pins in $I$ (a defect) and $P_+$ any defect anywhere. For all translated cubes $B_z$ of side $L_p=10^{37}$ put $X=L_p^{-3}\sum_z F(B_z)$. One defect gives $X=1$ and widely separated defects add. We prove
\begin{equation}
 \begin{aligned}
 C&\ge .9\gamma X,\\
 C&\ge(1-10^{-9}/8)\gamma P_+ +10^{-73}X .
 \end{aligned}
 \label{eq:mat-start}
\end{equation}

We relate defects to ideal excitations on the reference torus of side $10^{62}$. For each symmetry $g$ put $U_g=T^\dagger gW$, relabeling sites by its spatial action. Undoing $B$ leaves a number-conserving excitation matrix $\gamma\le h\le16$ because rescaling preserves the one-particle vacuum projector. Thus each ideal energy in trial coordinates is, up to a scalar,
\[
 \sum_{ij} h^g_{ij} a_i^\dagger a_j+\delta\sum_u R_u ,
\]
where the on-site fermion operators $c_i$ annihilate the ordinary product $o$, $a_i=U_g c_i U_g^{-1}$, $R_u=U_g Q_{b,u} U_g^{-1}$ and $h^g$ includes conjugation for antiunitary $g$. Section~\ref{sec:matter-f} restricts these fields to radius $D_f=4.2\cdot10^{43}$ with error below $10^{-1500}$ and action on $p$ at most $\ell=10^{-278}$. Conversely $U_g^{-1}F(\{i\})U_g$ has norm at most $\ell$ on inputs fixed to $o$ within $D_r=3\cdot10^{28}$ of site $i$, with arbitrary exterior.

\paragraph{Range of the excitation matrix.}
To localize the energy, first approximate $h$ within $10^{-600}$ in norm by a Hermitian matrix of range $d=2.1\cdot10^{14}$. Sum supremum norms of axial momentum derivatives with weights $u^a/a!$, $0\le a\le j$, $u=(500j)^{-1}$, $j\ge512$. Positive orders along the uniform path cost $\le30u$ by Sec.~\ref{sec:matter-f}, also for $\mathcal A^\delta$ by averaging left and right scaling. For the Kato rotation $B$ we use the \emph{unscaled} path of Sec.~\ref{sec:matter-c}. At its gap bound $g_*=.00195$ the resolvent at $i\xi$ has majorant $1.35/\sqrt{g_*^2+\xi^2}$. Integrating the resolvent difference bounds positive orders of the projector by $30u/[2(g_*-30u)]$. Inserting the stage derivative ($\le16+30u<40$) between two resolvents bounds the projector derivative by $40(1.35)^2/(2g_*)$. Thus $10^7$ covers the Kato commutator including the threefold time change. Integrating by parts along a largest displacement bounds the Fourier tail beyond $r$ for either generator or matrix by
\[
 26\cdot10^7\frac{3j r^3}{j-3}
 \left(\frac{500j^2}{2.718r}\right)^j ,
\]
using $\le26l^2$ points per shell and $j!\le3j(j/2.718)^j$. At $j=2000$, $r=500j^2$ the tail is below $10^{-830}$. Retain antiperiodic signs. The truncated one-body generator has integrated norm $\le(4+1+16)/(2g_*)+1<6000$. Truncate the ordered series of $B$ at degree $50000$, costing below $2(.327)^{50000}$ besides the Fourier error by unitarity. Conjugating $\mathcal A^\delta$ and taking the excitation block uses range $100001r<d$.

\paragraph{Localizing the positive energy.}
To bound the energy in each cube without losing hops across its faces, we split the range-$d$ hopping into positive terms on overlapping cubes. Take products $w_y$ of three translated windows $\sqrt{2/(k_s+1)}\sin[\pi l/(k_s+1)]$ on $1\le l\le k_s=3\cdot10^{44}$, zero outside. Then $\sum_y w_y(i)^2=1$. Weighting both fields and summing multiplies a hop by the overlap $\sum_y w_y(i)w_y(j)$. Divide each nonzero entry by this overlap to recover the hopping exactly.

Along each axis of the compressed matrix, multiplying by the overlap averages conjugation by $e^{i\theta l}$ with the even density given by the squared Fourier transform of the window divided by $2\pi$. Its second moment is $\le(\pi^2/2)[1-\cos(\pi/(k_s+1))]<25/k_s^2$. At bandwidth $d$, Bernstein's inequality bounds the second derivative of the conjugation by $d^2$ times the matrix norm. Thus the three-axis multiplier differs from identity by at most $38(d/k_s)^2$ and its inverse by $40(d/k_s)^2$ by geometric summation. The corrected compression still exceeds $(1-10^{-11})\gamma$.

Let $h_y^g$ be the corrected compression for symmetry $g$. Denote the restrictions of $a_i,R_u$ to radius $D_f$ by $\tilde a_i,\tilde R_u$, using normalized exterior trace for $R_u$, and evaluate $w_y$ at the site of each label. Since $R_u$ is a projector we write it as its own square before restriction. The resulting positive energy on one window is
\[
 \begin{aligned}
 Y_y=\int_{\mathcal G}dg\,\Big[
   &(w_y\tilde a)^\dagger h_y^g(w_y\tilde a)
   \\[-2pt]
   &+\delta\sum_u w_y(u)^2\tilde R_u^\dagger\tilde R_u
 \Big].
 \end{aligned}
\]
Fewer than $10^7$ labels per site give $\|Y_y\|\le10^{10}$ and $\langle Y_y\rangle_p\le10^{10}\ell^2$.

\paragraph{Counting defects.}
We first count ordinary fermion and register excitations with exact fields in each symmetry frame. The matrix bound weights each by $w_y^2$. Write these weights as integrals of indicators of $I=\{w_y^2>t\}$ over $t\ge0$. Keep sites $I^-$ whose $D_r$ neighborhoods lie in $I$. For $J\subset I^-$ write $J^+$ for its $D_r$ enlargement. With $N_o$ counting ordinary excitations and $\zeta=10^{-13}$,
\[
 U_g^{-1}F(J)U_g\le (1+\zeta)N_o(J^+)
       +(1+1/\zeta)|J|\ell^2 .
\]
Indeed, split the input into the component pinned to $o$ throughout $J^+$ and the orthogonal component. Apply the squared triangle inequality. Use the single-site bounds on the first component and $N_o(J^+)\ge1$ on the second. Take $J=I^-$ for $P_+$, or $J=I^-\cap B_z$ summed with weight $L_p^{-3}$ for $X$. The latter counts any site at most $(1+2D_r/L_p)^3$ times. The integrated additive loss is at most $(1+1/\zeta)\ell^2$ in either count.

With restriction and averaging, the loss is below $10^{16}\ell^2$ per window. Even this small loss would grow with volume if charged to every window. Instead, compress $Y_y$ on both sides by $Q_y$, the projector onto a defect in the window enlarged by $D_f$. This preserves the target events and multiplies the loss by $Q_y$. The resulting inequalities involve only the enlarged window, so they lift to every even $n>2M$ with the same winding signs. For commuting twists use a common flat gauge on each window. Symmetry averaging absorbs constant rotations.

Keeping only the interiors $I^-$ and summing over translations at a chosen defective site retains at least $1-12D_r/(k_s+1)$. In one axis a superlevel interval loses at most $2D_r$ sites and the peak squared weight is $2/(k_s+1)$. Minima on a cube factor across axes. Choosing one defect globally or in each occupied $B_z$ gives, before losses, lower bounds $A P_+$ and $AX/(1+2D_r/L_p)^3$ for $\sum_y Q_yY_yQ_y$, with
\[
 A=\frac{(1-10^{-11})(1-12D_r/(k_s+1))\gamma}{1+\zeta}.
\]

\paragraph{Transfer to other volumes.}
To control errors per excited region on every torus, first sum $Y_y$ on side $10^{62}$. This restores range-$d$ hopping and differs from the short part $H_0$ of Sec.~\ref{sec:matter-f} modulo a scalar by $\le E=8485\cdot10^{-132}$, including $10^{193-600}$ for hopping. We cannot charge $E$ to each site. Instead, extract from this difference all nonconstant operator strings with a given smallest enclosing box, so that cancellations within the box are retained. Partition each physical axis into intervals of lengths $b'=k_s/2$ to $2b'$. After summing windows, products of two restricted fields span $\le2D_f+d<3D_f<b'$. For boxes of one or two intervals per axis trace out the exterior by normalized trace, then apply identity minus normalized trace on each outer block layer. In the Majorana and traceless register basis this selects strings with precisely that minimal box. Each box costs $2^6E$ since each of six face subtractions costs at most two. There are at most eight box shapes per corner. Box and collars lift together with identical traces since $4k_s+6D_f+20\cdot10^{35}<2M$.

The other short-range errors are $J_0$, bounded by $10^{20}a_0$ per center, and $Y_y-Q_yY_yQ_y$, bounded by $3\cdot10^{10}\ell$ by positivity. Their centered sum with the box terms annihilates $p$. The subtraction of Sec.~\ref{sec:matter-f} at block length $k_s$ enforces this term by term. Initial radii below $3k_s$ give radius $80k_s$ and norm factor $256000$. Counting centers around occupied cubes, with $w=160k_s+L_p+1$, the loss per $X$ is at most
\[
\begin{aligned}
 &256000\big[w^3(10^{20}a_0+3\cdot10^{10}\ell)\\
 &\qquad+512(2+w/b')^3 E\big]\\
 &\quad+w^3 10^{16}\ell^2+10^{-6000}<10^{-85},
\end{aligned}
\]
including compressed losses and the long remainder. This proves the first bound in Eq.~\eqref{eq:mat-start}. Combining it with the $P_+$ estimate in proportions $10^{-9}/16$ and $1-10^{-9}/16$ gives the second. This supplies the input to Sec.~\ref{sec:matter-f}. There the reserved $10^{-73}X$ covers the cost of restoring the couplings to $p$. Applying Eq.~\eqref{eq:mat-small} at $u=1$ without perturbation, we conclude that at flat links the joined system has a unique vacuum and
\begin{equation}
 \operatorname{gap}\ge(1-10^{-9}/4)\gamma .
 \label{eq:band-sharp}
\end{equation}

\subsection{Light modes and the paired vacuum at fixed links}\label{sec:patch-c}

A mirror excitation should cost nearly $\gamma$ even in a weakly curved gauge field. To isolate it, we first separate the light modes in a comparison Hamiltonian. Joining these modes to their reflection gives them a temporary mass. We can then test the rest of the matter by looking for excitations of the joined system. We will need its gap only at small curvature, but the electric energy differentiates the vacuum preparation with respect to the links. We therefore extend the preparation to all links with three continuous derivatives. As in Sec.~\ref{sec:patch-b}, a pin specifies a local reference state. Our test for a defect in a region detects any departure from its pins.

\paragraph{A gauge-covariant momentum cutoff.}
Gauge transformations mix ordinary momenta. We replace momentum by the eigenphase $\theta$ of a unitary $Q$, chosen so that the light dispersion is precisely $\theta$ near the origin at identity links. Start with $Q_0(k)=\exp[-i\boldsymbol\sigma\cdot\hat k\,t(|k|)]$ on $\mathrm L$, $Q_0(0)=1$. Take $t(r)=r+(\pi-r)S((r^2-1)/3)$, reaching $\pi$ at $r=2$ to exclude the zone boundary. For $Q_{\rm raw}$ insert link products in each Fourier hop, averaging six coordinate orders with winding signs. Restore unitarity at small curvature by $Q=Q_{\rm raw} f_{\rm pol}(Q_{\rm raw}^\dagger Q_{\rm raw})$, with $f_{\rm pol}(y)=y^{-1/2}$ on $[1/2,3/2]$, cut off outside $[1/4,2]$ using rescaled $S$ here and below.

Write $t_{\rm p}=\max_p q_p$, $S_j(A)=\sum_m|m|_1^j\|A_m\|$ for Fourier coefficients $A_m$, and $\mathcal L$ for insertion in one order. Interchanging two adjacent steps inserts a plaquette~\cite{HJL}. This changes the transporter by at most $2t_{\rm p}$ since the $\mathbf{10}$ is the antisymmetric product of two fundamentals. Merging two ordered paths takes at most the product of their lengths in interchanges, so $\|\mathcal L(A)\mathcal L(B)-\mathcal L(AB)\|\le 2t_{\rm p}S_1(A)S_1(B)$. Reordering costs $2t_{\rm p}S_2(A)$.

For the average write $X_\pi=\mathcal L_\pi(Q_0)$ and $Y_\pi=\mathcal L_\pi(Q_0^\dagger)$ in order $\pi$, with bars denoting the mean. Reversal permutes the six orders, so $\overline Y=\overline X^\dagger$ and $\overline X=Q_{\rm raw}$. Thus
\[
 \begin{aligned}
 \|\overline{YX}-\overline Y\,\overline X\|
 &=\|\overline{(Y_\pi-\overline Y)(X_\pi-\overline X)}\|\\
 &\le4t_{\rm p}^2 S_2(Q_0)^2 .
 \end{aligned}
\]
For $t_{\rm p}<10^{-40}$, the single-order estimate and the bounds $S_1(Q_0)\le10^{18}$, $S_2(Q_0)\le10^{25}$ below give
\[
 \begin{aligned}
 \|Q_{\rm raw}^\dagger Q_{\rm raw}-1\|
 &\le2t_{\rm p}S_1(Q_0)^2+4t_{\rm p}^2 S_2(Q_0)^2\\
 &\le10^{37}t_{\rm p}.
 \end{aligned}
\]
In this range $Q$ is unitary and within $10^{38}t_{\rm p}$ of $\mathcal L(Q_0)$. At larger curvature $Q$ remains a contraction since for every singular value $s$ we have $s f_{\rm pol}(s^2)\le1$. Extend periodic functions of phase $\theta$ by replacing $e^{ij\theta}$ by $Q^j$ for $j\ge0$, $(Q^\dagger)^{-j}$ otherwise.

\paragraph{The comparison Hamiltonian.}
A smooth cutoff slightly wider than the patch decouples even its edge exactly. Start with the matter Hamiltonian of Eq.~\eqref{eq:mat-assembled} on each copy. To define $H_{\rm m,*}$ set $\alpha(\theta)=1-\chi_{1/64,1/32}(\theta)$. Replace the protected kinetic and mixing blocks $H_{\rm LL},H_{\rm LR}$ of Sec.~\ref{sec:matter-c}, transported as in Sec.~\ref{sec:matter-f}, by
\[
 \alpha H_{\rm LL}\alpha\ \pm[\theta(1-\alpha^2)](Q),
 \qquad \alpha H_{\rm LR}
\]
where $\alpha=\alpha(Q)$ and we include the adjoint mixing. For admissible links, modes through $|\theta|=1/64$ now have energies $+\theta$ on the original and $-\theta$ on its reflection. Joining them by $\chi_{1/128,3/256}(\theta)/512$ gives $H_J$. Since $3/256<r_\infty<1/64$, the join lies inside the patch and leaves a free annulus for exchanging light modes in Sec.~\ref{sec:patch-e}. On flat fields commuting holonomies shift momenta by their phases divided by $n$. Exact linearity there on the cutoff support makes $\alpha$ immaterial.

\paragraph{Relation to ordinary momentum.}
Near flat links we can bound the price of this decoupling by the curvature, up to the hopping errors. For a flat field $F$ with $\|U_\ell-F_\ell\|\le v_{\rm f}$ in the defining representation on each link, telescoping gives $\|Q(U)-Q(F)\|\le2\cdot10^{18}v_{\rm f}+2\cdot10^{38}t_{\rm p}$. For the smooth kinetic or mixing symbol $H$ take $\Theta(z)=(\log z)/i$ or zero respectively. For $|z-1|\le.2$, $B=(Q_0-z)^{-1}(H-\Theta(z))$ is regular. At $|k|\le.7$ it is a divided difference or zero. Elsewhere $Q_0$ has spectrum at least $2\sin(.35)$ from one.

The absolute Taylor sums in one coordinate through order four at radius $\rho_0=10^{-5}$ are below 2 for $Q_0$ and 100 for $B$. Cauchy's estimate at radius $t/2$ bounds coefficients one through four of $e^{-1/t}$ by $2,6,40,500$. The switch denominator exceeds $1/8$, giving sum below 13 at radius $.01$. On $1\le |k|\le2$, $|k|,\hat k$ vary by $<1.01\rho_0,3\rho_0$, the exponential by $<.12$. For $B$ use the logarithm series through norm $.71$ inside and inverse norm below three outside. With Taylor sum $C$ and $m=j+2$, Parseval and Cauchy--Schwarz on maximum-norm shells of size $\le26h^2$ give $S_j\le\sqrt{312}\,3^j C m!\rho_0^{-m}$ for $j=1,2$.

Thus the coefficients $B_j$ in powers of $z-1$ have $S_1(B_j)\le10^{20}5^j$ and $\|\mathcal L(B_j)\|\le101\cdot5^j$ if $v_{\rm f}\le10^{-21}$. Let $P$ project onto $|\theta|\le1/32$. Apply $\mathcal L$ to $H-\Theta(z)=(Q_0-z)B$ and multiply coefficient $j$ on the left by $P(Q-1)^j$. Replacing $\mathcal L(Q_0B_j)$ by $Q\mathcal L(B_j)$ costs at most $103\cdot10^{38}5^jt_{\rm p}$ before multiplication. Since $5\|P(Q-1)\|\le5/32$, summing the telescoping series gives $\|P(\mathcal L(H)-\Theta(Q))\|\le10^{41}t_{\rm p}$. Each change has input or output in $P$. Including adjoints gives $10^{43}t_{\rm p}$ on one particle and, by coarse rank, $10^{50}n^3t_{\rm p}$ on Fock space, plus the hopping errors of Sec.~\ref{sec:matter-b}.

\paragraph{A singlet reference for the joined copies.}
The pairs in $o$ carry charge. For a gauge-covariant preparation we instead form a singlet at each site by combining the two copies. Take constant registers and fill the negative modes of $\sigma_x\otimes S_0$, where $\sigma_x$ exchanges copies and $S_0=\mathrm{diag}(+1,-1,+1,-1)$ in order $\mathrm L,\mathrm R,\mathrm L',\mathrm R'$. Each pin is even by spin multiplicity and invariant by unit determinant. Write $o_{\rm s}$ for their product. Its particle--hole matrix $A_0$ has nonnegative anticommutator with the unscaled joined matrix at identical pairing fields. Kinetic terms have opposite signs, mixings reverse $S_0$ and pairings cancel against the hole sign. Only the positive join remains. Since $A_0^2=1$, at interpolation fraction $t$ the squared gap along the straight path (the cone) is $\ge(1-t)^2+t^2/512^2>.00195^2$ by Sec.~\ref{sec:matter-c}.

\paragraph{Independent pairing fields on the two copies.}
The cone ends at identical pairing fields $(X,X)$. To obtain independent $(X,Y)$, switch copy two to $Y$ on opposite corners (binary parity classes $\{a,7-a\}$ for $a=0,1,2,3$), then switch all cube centers from $X$ means to $Y$ means. Each face changes at most one corner per step, giving at most eight entries with center and references. Subtracting listed columns from eight times each mean leaves at least four independent summands, disjoint for $X,Y$.

The phase must agree with the preparation of Sec.~\ref{sec:matter-d}. Correct transport on edge $(a,b)$ by $\exp[-\int\Phi(c,a,b)\,dc]$ for a common constant orientation $c$ integrated with uniform measure. Closedness on the tetrahedron with vertex $c$ cancels composition phases on triangles with third vertex $(\mathbf e_5,\mathbf e_5)$. On the cone the varying sector has zero curvature. Indeed $iD_{\rm c}A_0$, with $D_{\rm c}$ the copy sign, exchanges the two spectral subspaces (Sec.~\ref{sec:matter-f}), so the curvature trace equals its negative. The collapsed face has zero flux as well. Thus transport factors through the constant pair. Subsequent flux splits by copy, giving the same ideal superposition up to overall phase.

\paragraph{Local preparation from the singlets.}
The local trial $W_{\rm s}$ implements this path in 28 intervals, one for the cone, five moving and 22 idle (Sec.~\ref{sec:matter-f}). Only the cone acts on coarse modes. After approximating the moving generators we project them onto the primed modes and holes of copy two as in Sec.~\ref{sec:matter-d}. For this trial alone extend each single-register matrix $C$ to inactive states by $ICI^\dagger+(1-II^\dagger)\operatorname{tr}(C)/\dim\operatorname{dom}I$ with embedding $I$. This extension is unital and completely positive. Average each generator over the subgroup of $\mathcal G$ preserving every scheduled pair of parity classes. Its generators are global $\mathrm{SU}(5)$, both antiunitaries and the proper cubic rotations that change axis signs without permuting the axes. Transport to each center as in Sec.~\ref{sec:matter-e}. Translations by even steps on each axis preserve the schedule. For general translations carry the schedule along with the comparison.

\paragraph{Testing the prepared state.}
In $\mathrm{SU}(5)$ at $n\ge10^{174}$ we test for defects after undoing $W_{\rm s}$. Section~\ref{sec:patch-e} treats smaller sides. We will prove that at every admissible field the joined matter has a unique vacuum and a gap of at least $.99875\gamma$. First we bound the coupling of the trial vacuum to defects and its variation with the links. We then estimate the cost of a defect in a local gauge and restore the coupling. Finally, averaging over translated cubes removes the choice of gauge.

Write $e_i=10^i$, $\mathcal V(r)=(2r+1)^3$, and $p_\Lambda$ for the projector onto pins of both copies and all generations in $\Lambda$. Then $P_+=1-p_{\rm all}$ detects any defect. As in Sec.~\ref{sec:patch-b}, we also count how many separate regions are excited. For cubes $\Lambda$ of side $e_l$, put $X_l=e_{-3l}\sum_\Lambda(1-p_\Lambda)$, summing over all translates. An isolated defect contributes one at each scale. Thus $X_{37}\le X_{29}\le N_{\rm def}=X_0$.

\paragraph{Assigning the vacuum transitions.}
Even the vacuum can contain defects because the trial preparation is inexact. Set $\widetilde H_J=W_{\rm s}^\dagger H_J W_{\rm s}$. At flat links first consider its short part $H_0$ of radius $D=e_{35}$ from Sec.~\ref{sec:matter-f}. Resolve $H_0o_{\rm s}$ by nonempty defect set $S$, adding all sources of a given component $v_S$ before estimating its norm. On an even cube $\Lambda$ of side $d$, orthogonality and the mean of the eight parity classes give
\begin{equation}
 \left\|\sum_{S\ne\varnothing}\frac{|S\cap\Lambda|}{d^3|S|}v_S\right\|
 \le (593e_{-302}+e_{-9000})d^{-3/2}.
 \label{eq:pin-col-pre}
\end{equation}
Indeed, $|S\cap\Lambda|/|S|\le1$ lets us drop one factor of this ratio in the squared norm. This estimates one column on the product input.

To form the operator $J_{\rm res}$ that restores these transitions, use all translates of the cube of side $b_{\rm cube}=10.1e_{138}$. Assign each pattern with weight $|S\cap\Lambda|/(b_{\rm cube}^3|S|)$, which sums to one over translates. Group patterns by the least enlargement $d_i=2D\cdot2^i$, $i\ge0$, covering $\operatorname{diam}_\infty S$. Denote by $B_i$ the cube enlarged by $d_i$ on each face and by $v_{\Lambda i}$ the weighted sum in this class, stripping off exterior pins. Use
\[
 |v_{\Lambda i}\rangle\langle o_{{\rm s},B_i}|+\mathrm{H.c.}
\]
tensored with identity outside $B_i$. All short terms use the single bra on $B_0$. Since the column is orthogonal to its pin, adding the adjoint leaves its norm unchanged. Only on this final common input do we use $316$ in place of $593$ in Eq.~\eqref{eq:pin-col-pre}, by Eq.~\eqref{eq:ang-price}.

\paragraph{Locality and electric energy.}
In restoring $J_{\rm res}$ we must control both its size and its link derivatives. The first controls the range of the rotation following the vacuum, the second its electric energy. For general links restrict each row of $\widetilde H_J$ to radii $R_j=e_{136}j^6$, $j\ge1$, as detailed below. Apply the same assignment to the first restriction and then to each successive difference, keeping $d_i$ and its pin bra fixed across restrictions. Thus the sum $J_{\rm res}$ reproduces the entire nonconstant column of $\widetilde H_J$ on $o_{\rm s}$. The patterns in step $j$ have diameter at most $2R_j$, so there are at most $1+\lceil\log_2(R_j/D)\rceil$ classes, fewer than 512 for $j=1$. Sources lie within $R_j$ of $\Lambda$ and the bras extend by at most $2D+4R_j$. Thus the first assignment, including all paths, fits within radius $b_{\rm cube}/2+2D+4R_1+2<5.2e_{138}$.

For $e_{-498}\le\tau\le e_{-362}$ and $q_p\le2\tau$ within $5.2e_{138}$ of the center of $\Lambda$ the first assignment satisfies
\begin{align}
 \|J_{\rm res}^{(1)}(\Lambda)\|&\le0.99\cdot10^{-508},\nonumber\\
 \|\partial J_{\rm res}^{(1)}(\Lambda)\|&\le225\cdot10^{-159}+10^{-1696}.
 \label{eq:assigned-links}
\end{align}
Here $\partial$ tests simultaneous left tangents $T_\ell$ with $\operatorname{tr}(T_\ell^2)/5\le1$. At $\tau=t_\infty=e_{-362}$ multiply the first assignment by the product over those plaquettes of cutoffs falling from one to zero for $q_p^2\in[\tau^2,4\tau^2]$ via the normalized integral of $z^{40}(1-z)^{40}$. Each derivative of this cutoff costs $e_{425}/\tau$ since $\partial q_p^2=O(\tau)$. Keeping later differences unchanged gives $\widehat J=J_{\rm res}$ on admissible fields.

We first bound the tails. Truncate the raw and phase Fourier series at $e_{31}j^2$, the odd polar cutoff on the Hermitian dilation and its exponential series at $e_{40}j^2$, protected hops at $e_{34}j^2$. Parseval and $\|\partial_i^2 Q_0\|<10^3$ allow polar period $e_8$. Integration by parts as in Sec.~\ref{sec:matter-b} gives decay exponents $\sqrt{N/P}$ at degree $N$, $P=e_{10},e_{18},e_{11}$ respectively, leaving error $e^{-2e_9j}$ at radius $e_{104}j^6$. At fixed links generations evolve independently. For trial balls of radius $s=2e_{30}$ the integrated supremum over centers per generation is bounded by $2e_6\cdot17/(2\cdot.00195)+56\cdot128K^3(24+3\cdot.2501^2\cdot47^2)<e_{11}$ for the cone and moving stages. Reaching the edge takes $p\ge(e_{136}-e_{104})j^6/(4s)$ contacts. Allow $\mathcal V(e_{104}j^6+s)$ for the first contact. Each subsequent ball meets at most $(5s)^3$ centers, giving $[2e_{11}(5s)^3]^p/p!\le(.44/j^6)^p$ besides the initial factor and generation sum. Per cube a uniform error per source costs at most $e_4$ initially, since $(b_{\rm cube}+2R_1+2)^3<2b_{\rm cube}^3$ and weights are $\le b_{\rm cube}^{-3}$. At later steps $(b_{\rm cube}+2R_j+2)^3$ sources and at most $512+6j$ classes give the bound $e_{600}j^{24}$. Later differences are $\le e^{-e_5(j-1)}$ through 28 derivatives. Use ordered differences of step $e^{-e_6(j-1)}$ on error $e^{-e_9(j-1)}$. Path insertion on $\le e_{411}j^{18}$ centers bounds the next derivative of order $k$ by $e_{90+1372k}j^{24k}$.

For $j=1$ we need sharper control of the matter support. Project the fermion endpoints of each bare quadratic row onto radius $e_{34}$ about its anchor, retaining all link paths, and restrict the trial to $2e_{59}$. The phase estimate below at $k=500000$ gives error $3e_{20}[11e_{21}k(k+1)/(14e_{34})]^k<e_{-150080}$. Weight trial radii $r_i=200000(256\cdot2^i)^2+e_{10}+4$ by $e^{4e_{-13}r_i}$ through $i=14$. The layer bounds $3e_{11}+6$, then $6e_{100}e^{-256\cdot2^{i-1}}$ from Sec.~\ref{sec:matter-f}, give propagation exponent $<-e_{45}$ and terminal error $e^{-1150000}$ per center. Differencing at step $e_{-4000}$ with second derivative $\le e_{2200}$ costs at most $e_{-1696}$ after assignment.

\paragraph{Summing in a common gauge.}
Curvature accumulates along long paths. We therefore compare to flat links in narrow slabs, where the transverse dimensions alone control the error. Choose a point of $S\cap\Lambda$ for each contributing pattern and use one gauge for all patterns chosen in the same $b_{\rm cube}\times l\times l$ slab, $l=2e_{12}$. The pins and defect tests are invariant. Root a coordinate tree on each midline, taking the long direction first. Backtracking leaves only transverse strips in a link comparison. For matter and path radii $r,t$ the maximum and rms displacements are bounded by $U_\alpha(r,t)=2.01[\alpha(l+2r)+2t+4]\tau$, $\alpha=1,.541$ respectively, since the transverse distance sum has mean square $\le7(l+2r)^2/24+1/3$. Cauchy--Schwarz over $\mathcal V(r)$ centers per pattern and orthogonality give a multiplier
\[
 \begin{aligned}
 C(r)&=b_{\rm cube}^{-3}\sqrt{\mathcal V(r)N(r)},\\
 N(r)&=(b_{\rm cube}/l)^2(b_{\rm cube}+2r)(l+2r)^2 ,
 \end{aligned}
\]
where $N(r)$ counts center and slab pairs.

For patterns contained in $\Lambda$, every creation operator requires the same input pin there and the outputs for distinct sets are orthogonal. The extra pin projections in $B_i\setminus\Lambda$ are contractions. Thus the column estimate bounds the operator even across classes. For patterns crossing a face, the number of pairs is at most
\[
 \begin{aligned}
 &[(b_{\rm cube}+2r)^3-(b_{\rm cube}-2r)^3](2+2r/l)^2\\
 &\hspace{5em}<e_{-60}N(r)/512^2
 \end{aligned}
\]
through $r=e_{60}$. Hence we can sum over classes at the boundary with a relative allowance $e_{-30}$. For derivatives first differentiate the actual links, then rotate the tangents in cubes of side $T=e_{30}$. This avoids differentiating a tree gauge. The same count gives
\[
 C_T(r)=\sqrt{\mathcal V(r)\left[\frac{1+(2r+2)/T}{b_{\rm cube}}\right]^3}.
\]

Lift flat intervals to the antiperiodic torus of side $e_{62}$. On a register-dependent trial increment of radius $u\ge110$ an insertion costs $D_6(u)=24.1q_b\cdot3u(u+1)(2u+1)^2$, summing endpoint distances with defining norm at most two, six registers, both legs and $.1q_b$ for fermions. Put $Z_6=3\cdot24349761967$ from the weighted sixth moment of Sec.~\ref{sec:matter-f}. The integrated derivative per center costs $Z_6D_6(110)+e_{80}<J=45e_{144}$. Two insertions cost $Z_6D_6(110)^2\sup_u (u/110)^2 e^{-.00002u}+e_{200}<e_{288}$, including homogeneous fermions and tails. Beyond layer four the first derivative is $<e_{-1300}$.

\paragraph{The first variation on the prepared state.}
On the reference product we can average the derivatives of the interpolation poles, which can be large for nearly dependent columns. For each pole list at $x$, let $\sigma_i=\|c_i^T M^+\|$ be the norm for label $i$ defined in Sec.~\ref{sec:matter-d}. Set $D_x$ to $16/3$ times the maximum of one and all these $\sigma_i$. Only edges and phase triangles are differentiated, with at most seven columns including one reference. For $\sigma_i>s$ a shifted uniform orientation must lie within $1/s$ of a subspace of codimension at least four. The four-coordinate density bounds this probability by $6s^{-4}$. Summing over $4\cdot15\cdot16\cdot2$ ranks, faces, labels and copies and integrating the tail of $D_x$ above 56 gives $\|D_x\|_2^2\le56^2+11520(16/3)^4/56^2<79^2$. At row rank $n_*=8(30+32\cdot19^3)$ use the trace norm bound $\|\cdot\|_1^2\le n_*\|\cdot\|_{\rm HS}^2$. Bound factors right of the differentiated diagonal uniformly and sum squared columns over rows before averaging. Period two gives $79\sqrt8\,n_*$ times the remaining norms.

At radius $r'=165892$ factor out speed $6.75r'D_x$ for the link derivative. At gap $.02$ the two-resolvent integral bounds link and path derivatives by $u'=50\cdot25$, $v'=200\cdot25$. The three-resolvent integral and pole bounds of Sec.~\ref{sec:matter-d} give $w'=10^5\cdot25+50\cdot200\cdot50^2$ for the mixed derivative. Allow $f=5e_{23}$ for fermion insertions by weighting five layers by $72r_i$. On the evolving pin state the register insertion is bounded by
\begin{align*}
 Z&=45e_{27}>300\cdot79\sqrt8\,n_*\,6.75r'\\
 &\quad\times[2w'+2u'v'+u'(v')^2+2w'v']\\
 &\quad+12\cdot24\cdot52\cdot9r'\mathcal V(r')+2f+e_{20},
\end{align*}
including commutator and phase. We allow 300 for stages and copies, 52 for both projected endpoints by $4\cdot122e_{136}e_{-137}+3$ including harmonic tails. From order 576 the tail is $\le54\cdot28\cdot3\cdot576e_{230}\mathcal V(3e_{30})(.285)^{576}<e_{20}$.

Commute each insertion with the full flat sum minus its pin expectation. Acting first on pins, this sum gives norm $<e_{-120}$ by Sec.~\ref{sec:matter-f}. In reverse order registers commute with the order-one (fast) quadratic below and fermions create at most two fast excitations. Subtract partial pin expectations in the insertion ball so only overlapping rows contribute. For the short angular terms let $S_a,H_a$ bound strength per center and radius at fixed flags for both copies of all three generations [Eqs.~\eqref{eq:mat-strength} and~\eqref{eq:prop-halo}]. With
\begin{align*}
 a_*&=213e_9,\quad S_a=8896e_{-41},\quad H_a=1037000010,\\
 c(t)&=4S_a\mathcal V(t+a_*)+800000\delta\mathcal V(t)
\end{align*}
the register and fermion bounds are $A_r=c(a_*)Z+e_{26}+e_{15}$ and $A_f=[16+c(36e_{11})]f+e_{26}+e_{15}$ by coarse rank for slow mixing.

For the direct angular variation, undo the ordinary rotation on each symmetry image separately. Before rotation the density preserves constant registers. Thus Eq.~\eqref{eq:ang-charge} controls the charge on either side on the ordinary prepared input. On the flat lift we may allow $e_{22}$ per charge. Indeed replacing the ordinary state by the singlet trial costs at most $3x(e_{62})$ in norm by Eq.~\eqref{eq:ang-align}, negligible even with the full charge. The core restriction of the attenuated unitary density costs less than $10^{-740}\delta$ per density [Sec.~\ref{sec:prop-step}], also negligible here. On a ball of radius $e_{35}$ Eq.~\eqref{eq:mat-occ} also bounds the off-pin amplitude of the true flat vacuum by $(2e_{35}+e_{37}+2)^{3/2}d_{\rm occ}<e_{-181}$. Even allowing $e_{161}$ for the unrestricted derivative, the core therefore costs at most
\[
 3000e_{22}S_a H_a\mathcal V(H_a)+2e_{161-181}+1
 <101e_{28}.
\]

The discarded part in Eq.~\eqref{eq:prop-halo} includes the error of replacing the finite product by the attenuated unitary. It retains radius $r_H$. The active flags commute with the transport, so the derivative acts only on the two transport factors. Each endpoint uses at most $3r_H$ links. For each insertion the defining generator has norm $\le2$ by tracelessness. In one copy and generation the register and fermion charges therefore cost at most $2q_b+4(60+64K^3)<7q_b$. Summed over all six densities at a center the tail derivative is bounded by
\[
 2(3r_H)\mathcal V(r_H)(7q_b)\,6967\cdot10^{-698}
 <e_{-462}.
\]

For the quadratic terms we can exploit the orthogonality of different hops. Sum squares over starting sites first. Translated steps use each link once and short displacements occupy disjoint entries. Cauchy--Schwarz along paths and the charge trace thus bound the squared Hilbert--Schmidt derivative of $Q_{\rm raw}$ per unit Euclidean tangent by $60\sum_h |h|^2\|Q_{0,h}\|_{\rm HS}^2$. The sum before the factor 60 is $\pi^{-2}\int_0^2[r^2(t')^2+2\sin^2t]dr<19$ by $0\le t'<14$, $\int t'=\pi$. Longer hops cost $2S_2/n$ times the charge factor. Allow 35 after polar differentiation and 20 per axial block. Write $H=(Q_0-1)B_*$, $\|B_*\|\le2.8$. For unit $z,w$ the small arc and slope 600 give $|(\alpha(z)-\alpha(w))(w-1)/(z-w)|\le20$. Including angle and join gives squared bound $2[(20+154\cdot35)^2+2(20+57\cdot35)^2+350^2]<e_8$. Restrict insertions and endpoints to $4e_{14}$ by integrating the two remaining powers of $Q_0$ by parts 6500 times at radius $115e_{-12}$. Through power $2e_{12}$ their Taylor sums are below $e^{4700}$ by the switch estimate, giving discarded moment $26e_{2112}(11e_{13})^5\,6500!/(12650)^{6500}<e_{-2260}$. Sum in cubes of side $m=e_{16}$, convert to trace norm with rank $\le e_4m^3$ and count $\le7^3$ cubes per pattern per slab. This gives
\[
 \frac{\sqrt{7^3(b_{\rm cube}/m+7)(l/m+7)^2}}{b_{\rm cube}^2l}
 e_{12}m^3U_1(3m,2m).
\]

\paragraph{Summing the variations.}
We combine these estimates to bound the first variation of the residual, in units of $e_{-514}$. The bounds $C(r)A U_{.541}(r,t)$ are below $269,27,2809$ at $(r,t,A)=(64e_{10},2e_7,A_r)$, $(116e_{10},22e_{10},A_f)$ and $(a_*,2e_9,101e_{28})$. The growth in Eq.~\eqref{eq:ang-radius} plus $16e_9+2\cdot12660000+H_a$ fits $a_*$. Overlapping commutators use $3a_*$ or, for fermions, $r_2+3a_*+30e_{10}$. Layer three, $24e_{10}C(2e_{12})U_1(2e_{12},e_{12})$, and the quadratic add less than 1 and 406 units. For the direct change of the discarded angular part keep the entire trial conjugation, an isometry. Even with the largest matter and path radii and a sum over classes its contribution in absolute units is
\[
 512 C(e_{60})U_1(e_{60},3e_{104})e_{-462}<e_{-785}.
\]

For higher orders we can afford a larger overlap volume because every insertion brings another power of the link displacement. Split each bare row into its value at flat links (the fixed row) and its change (the varying row). Write $\mathcal U_{a,b}$ for conjugation $X\mapsto W_{\rm s}(b,a)^\dagger X W_{\rm s}(b,a)$ on the trial interval $[a,b]$, and $\mathcal U^0_{a,b}$ for its flat counterpart. With $\Delta G(t)$ the change of skew generator, Duhamel's formula reads
\[
 \begin{aligned}
 \mathcal U_{a,b}X={}&\mathcal U^0_{a,b}X\\
 &+\int_a^b\!dt\,\mathcal U_{a,t}
 [\mathcal U^0_{t,b}X,\Delta G(t)] .
 \end{aligned}
\]
Iterate on the outer evolution, keeping it exact at the sixth commutator on fixed rows and at the fourth on varying rows (third for derivatives). For the trial comparison $W=24e_{60}\tau$ bounds the displacement. Use $B=e_{44}W$ to allow quadratic link paths out to $3e_{104}$. Only projected matter supports enter the overlap counts. With $g=J\mathcal V(2e_{59})+1$ put
\[
 c_i=4[J\mathcal V(2e_i)+1+ge_{-550}],\quad G=\max(1,8gW).
\]
Each overlap within $e_i$ costs $c_iW$, or $c_i$ when differentiated. Use $i=23$ on fixed terms by Eq.~\eqref{eq:mat-prep-short}, $34$ on wide quadratic changes. Stop at the first error from restricting $\mathcal U^0$. For input and derivative norms $x,y$, its derivative with $\mathcal U^0$ fixed costs $2e_{-550}[(1+4gW)y+(4g+8g^2W)x]$. For values cancel the fixed zeroth order first. We can omit the flat angular tail from this iteration. By the first Duhamel integral, changing its conjugation costs $\le2gW e_{-694}$. Differentiating the entire conjugated tail costs $\le e_{-462}+2g e_{-694}$. Including the assignment factor $e_4$, these costs are below $e_{-660}$ and $e_{-364}$ respectively.

At second order we need a smaller radius for the multiplicity than for counting contacts. In the flat trial coordinates the two insertions and the fixed row form a connected chain of at most three supports. On the all-active input keep each support within $2e_{13}$. Indeed $r_4<4e_{12}$, and the first omitted layer costs $6e_{100}\exp(-4096)$ before multiplication by the unrestricted derivative bound $D_6(2e_{30})^2<e_{500}$. Keep the flat quadratic through $4e_{12}$ by the Fourier estimate of Sec.~\ref{sec:matter-c} at order $10^4$, and the angular core through $H_a$. For the flat evolution use the proof of Eq.~\eqref{eq:ang-radius} with $4\mathcal V(2e_{13}+12660000)e_{-83}<8e_{-41}$ per long contact through order 48. The three supports therefore fit radius $2e_{14}$. Project the summed column onto pins outside this radius. On the orthogonal complement subtract these local approximations and use the original, larger supports for the errors.

Sum the inner commutator on fixed rows first. Its norm is $\le4J\mathcal V(e_{23})e_4<e_{221}$ and $<e_{68}$ on pins. Using the pin bounds on the rightmost factor in each order costs $1000\mathcal V(e_{24})(2Je_{68}+4e_{221+35})<e_{333}$ for two linear insertions. The single second derivative costs $e_{338}$ for $\mathcal V(4e_{13})$ overlapping rows. With $u=U_1(2e_{23},2e_{23})$ this gives $2C(2e_{14})e_{338}u^2$. Orders three through five cost
\[
 C(2e_{23})[2e_{660}u^3+e_{900}u^4+e_6(c_{23}u)^5].
\]
On varying rows two derivatives cost $e_{300}$ on the angular core and $e_{100}$ on the quadratic by expanding the inverse square root at Gram error $<.01$. The growth bound keeps the first two overlaps on the linear part within $2e_{17}$. Allow $24\cdot512$ times
\begin{align*}
 &C(2e_{23})[e_{310}u^2+e_{130}(c_{23}u)^3u]\\
 &+C(2e_{17})e_{331}u^2+C(e_{35})e_{130}B^2 .
\end{align*}
For the exact last intervals add $4C(e_{60})$ times
\begin{align*}
 &300[(c_{34}W)^4e_{130}B^2+(c_{23}W)^4(e_{127}W+e_{30}B)\\
 &\qquad+(c_{23}W)^6e_4]+e_{-146}W+e_{-260}B .
\end{align*}
This includes restoring $e_{186}$ centers and the first restriction error. At $\tau=e_{-362}$ higher orders add $<205$ units. Including $984840$ for the flat column gives $<988557$ units, proving the norm bound~\eqref{eq:assigned-links}.

A link derivative can remove one power of the displacement. We now measure its cost in units of $e_{-159}$. Use $W=12e_{60}\tau$, $B=e_{44}W$, $W_0=12T\tau$, $v_i=c_iW$. Combine commutators and use individual quadratic ranks. The linear coefficients $98e_{27},e_{10},e_{31},24e_{28}$ times $C_T$ at $116e_{10},2e_{12},2e_{12},4e_{14}$ give $1,1,3,170$ units. Higher fixed orders cost
\begin{align*}
 &C_T(2e_{23})(e_{344}+e_{590}W_0)W_0\\
 &+C_T(e_{24})e_6(T/e_{60})^2\sum_{i=3}^5 i v_{23}^i/W ,
\end{align*}
retaining two short factors from third order. For quadratic and angular rows take $(i,j,s,D_1,D_{\rm var})=(34,17,B,e_{55},300e_{232}B)$ and $(28,14,W,e_{127},e_{301}W)$, where $D_1,D_{\rm var}$ bound the derivative and its change. With $F(v)=v(1+s/W)+v^2(1+2s/W)$, differentiating input or commutator adds
\[
 100[C_T(e_j)D_1 F(v_j)+C_T(e_{i+1})D_{\rm var}(1+F(v_i))].
\]
For the exact outer interval allow $512C_T(e_{60})$ times
\begin{align*}
 &e_6(G+6)v_{23}^6/W+e_{-95}\\
 &+100\sum(v_i^3D_{\rm var}+v_{23}^3D_1)[1+(3+G)s/W] .
\end{align*}
The sum runs over the two varying rows. The $e_{-95}$ allowance includes $e_{12-550}(ge_4+e_{127})(1+G)$ for the first restriction error and $e_{8+2(186+146)+14-550}W$ for two lifted insertions. Allow one unit for each of the two fixed contributions, two per varying row and one for the last interval. Thus $175+2+4+1=182$ units suffice before the absolute restriction error.

\paragraph{Transferring the energy bounds.}
We now bound the energy of a defect before restoring $J_{\rm res}$. Subtract the pin expectation and $J_{\rm res}$ from $\widetilde H_J$, leaving $C$ with $Co_{\rm s}=0$. Nonconstant registers can carry large gauge charges. To pay for transporting them, split the register coefficient in every symmetry frame as $\delta=.840\delta+.160\delta$. Since $.160\delta>\gamma$, the second part still pays for the same defect tests as the fermions.

First keep the windows of Sec.~\ref{sec:patch-b} with the original pin compression $Q_y$. The reserved part gives $.840\delta$ times
\[
 R_{\rm win}=\int_{\mathcal G}\!dg\sum_{y,u}w_y(u)^2
 Q_y\tilde R_u^\dagger\tilde R_u Q_y .
\]
On the rest use $.99999\gamma$ of the window bound $A$ in fractions $.99939,.00001,.00060$ for $P_+,N_{\rm def},X_{29}$ respectively. Summing the reverse single-site test over sites counts each ordinary excitation at most $\mathcal V(D_r)$ times. For cubes of side $L_{29}=e_{29}$ a shorter test improves this factor. At fixed flags each of the two preparations in the reverse one-site test, including homogeneous rotations, adds less than $e_{24}$ by Eq.~\eqref{eq:mat-prep-short}. Restoring the masks and taking the direct sum over flags gives radius $2(e_{24}+2r_H)<e_{27}$, so the normalized count loses at most $(1+2e_{27}/L_{29})^3=1.02^3$. The squared error on pinned inputs is at most $(2\ell)^2$ per site, $\ell=e_{-278}$, including the shorter restriction. Hence at flat links
\[
 \begin{aligned}
 &C-.840\delta R_{\rm win}+4e_{-65}X_{29}\\
 &\quad\ge .99999\gamma\left(.99939 P_+
 +\frac{.00001 N_{\rm def}}{\mathcal V(D_r)}
 +\frac{.00060 X_{29}}{1.02^3}\right).
 \end{aligned}
\]
The window transfer in Sec.~\ref{sec:patch-b} costs at most $e_{-85}X_{37}$. Changing the pin bras as in Sec.~\ref{sec:matter-f} costs at most $(e_{-130}+e_{-89}+e_{-6000})X_{37}$. Since $X_{37}\le X_{29}$, the displayed loss includes both costs and the extra pin error $(2k_s+e_{37}+1)^3e_{16}(2\ell)^2<e_{-400}$ per $X_{29}$.

\paragraph{Shortening the register tests.}
To compare charge costs locally, we need a test supported close to each register. On the flat lift let $B_u$ be the ball of radius $L_{29}$ about $u$, $F_u=1-p_{B_u}$ and $\bar R_u$ the normalized exterior trace of $\tilde R_u$ onto $B_u$. Put
\[
 R_{\rm reg}=\int_{\mathcal G}\!dg\sum_u F_u\bar R_u F_u .
\]
These positive tests include inactive registers. In the forward direction the same restriction at fixed flags gives an approximation of $R_u$ inside $B_u$ with error below $e_{-1495}$, since each of two conjugations has relative error below $e_{-1500}$. Normalized exterior trace fixes that approximation and at most doubles this error. Since $R_u$ is a projector, the two restrictions thus satisfy
\[
 \|\bar R_u-R_u\|+\|\tilde R_u^\dagger\tilde R_u-R_u\|<e_{-1490}.
\]
Moreover $\|\bar R_u p_{B_u}\|=\|\bar R_u o_{\rm s}\|\le2\ell$ by locality and the one-site pin estimate. For $w_y(u)\ne0$ the enlarged window contains $B_u$, so $0\le Q_y-F_u\le p_{B_u}$. Inserting $\bar R_u$ and changing the two compressions one at a time gives
\[
 \left|Q_y\tilde R_u^\dagger\tilde R_u Q_y-F_u\bar R_u F_u\right|
 \le (e_{-1490}+4\ell)Q_y .
\]
Both terms annihilate the window pin. Summing with $w_y(u)^2$ restores each shorter test once, and six registers per site give
\[
 \begin{aligned}
 &\delta|\langle R_{\rm win}-R_{\rm reg}\rangle|\\
 &\quad\le 30\delta\ell(k_s+2D_f+L_{29}+1)^3\langle X_{29}\rangle\\
 &\quad\le e_{-185}\langle X_{29}\rangle.
 \end{aligned}
\]
We obtain
\begin{equation}
 \begin{aligned}
 C\ge{}&.999375\gamma P_++2e_{-149}N_{\rm def}\\
 &+8.36e_{-5}\delta X_{29}+.840\delta R_{\rm reg}.
 \end{aligned}
 \label{eq:band-register}
\end{equation}

\paragraph{Stability on weakly curved fields.}
We first transfer Eq.~\eqref{eq:band-register} to links within group distance $d_*=.149e_{-199}$ of identity per link. Small curvature ensures this closeness in a local gauge, and need not do so globally. We will return to it by bounding the contributions that cross the boundary of each local gauge choice. For now we compare preparations without exciting the pins. Conjugate the change in the trial generator at $z$ by the preceding flat preparation and take the normalized trace outside radius $r=2e_{13}$. Call this $k_z$, its compression off the local pin $k_z^P$, and $k_z^o=k_z-k_z^P$. Let $\sum_z k_z^P$ generate $U_P$ and test registers on $U_P\psi$. For trace restriction $E_s$ to $s=146e_9$, integrated norms of $k_z,E_s k_z,k_z-E_s k_z,k_z^o$ are bounded respectively by
\[
 A=.016e_{-52},\ A'=.0048e_{-52},\ e_{-119},\ O=95e_{-166}.
\] The path insertion bound $Z_6D_6(110)+e_{80}<.032e_{147}$ suffices for $A,A'$. For register insertions within $s_0=12660000$ the singlet evolution of Sec.~\ref{sec:matter-d} adds at most
$4\cdot20504132001+21679064001+23739956520+362\cdot5e_6+672s_0+8e_9<s-s_0$.
The unital tensor extension preserves these supports, counting every register read. At radius $r$, $4\mathcal V(r+s_0)e_{-83}$ per contact bounds the 48-contact remainder by $(8e_{-41})^{48}$. Keep register rotations through $s_0$ and fermion rotations through $4e_{12}$, losing $<e_{-1400}$. For their product $F$, $F^\dagger\partial F$ costs $<e_{84}$ on the evolving pin. The full site action through $s_0$ annihilates the initial pin and commuting through the trial costs $\mathcal V(8e_{12})e_{44}$ at induced speed $6s_0$. Exterior fermions add $e_{65}$. Use this bound on the right and the unrestricted $e_{160}$ times the pin commutator $e_{50}$ on the left. With the first variation this gives $3[2d_*e_{35}+d_*^2(.105e_{231}+2e_{210})+e_{-550}]<O$.

\paragraph{Comparing the two conjugations.}
Keeping only $k_z^P$ preserves the pins. The discarded part $k_z^o$ matters most in the terms with no factor of $\delta$. To bound the error, sum the coarse quadratic \emph{before} commuting with $k_z$ on the common flat lift. Separate the slow $\delta/2$ mixing correction of one-body norm $\le8\delta$. The fast sum conserves pin excitation number and has one-body norm $\le8$ on 360 modes per site. Outside the momentum support of the $\mathrm R$--$\mathrm L'$ mixing (the bond) it averages the unscaled matrix with its commuting diagonal kinetic part. Inside it acts only on the joined $\mathrm L$ modes. The cone transports the negative subspace. Its fast evolution is independent of the pairing field throughout the invariant sector, hence unchanged by the unital extension for any flags. Later rotations act on the complement. Restoring localized sums costs $E=e_{-198}$ in the commutator since $e_{6+197+186+12-550}A<E/4$.

On the smooth lift before trace restriction each insertion is at most quadratic in fast fermions. Indeed, the flat evolution through the insertion time rotates these modes linearly and its other factor acts only on their coefficients. Thus its fast energy differences satisfy $|\Delta E|\le16$. Expanding $t\max(0,\min(1,2-|t|))$ on $[-\pi,\pi]$ at $\Delta E/16$ bounds the commutator by $64A$ (absolute Fourier sum below four by Parseval). The slow term contributes a factor $6\mathcal V(r)e_7\,8\delta<e_{12}$ by rank, giving $2e_{12}A+E$ overall. For $k_z^o$ the restored insertion on the pin has at most two fast excitations. Projecting the exterior onto pins bounds the interior quadratic on this column. The crossing block $M$ contributes $\|M\|_{\rm HS}$ per orientation and rank-one pin block. Indeed $a\mapsto\sum_i a_ic_i^\dagger w$ contracts by anticommutation for unit $w$, and exterior annihilators contribute $\|M\|_{\rm HS}$. Thus $20\cdot8\sqrt{360\mathcal V(r)}O$ suffices for the fast part, giving $J_o=2e_{24}O+E$ overall.

In subsequent evolution insert $k_y^o$ once by Duhamel. Since homogeneous evolution preserves norm, each intermediate contact costs $\beta=4\mathcal V(2r)A<e_{-10}$. Through 5000 contacts the reach is $u_0=71e_{21}$, the remainder below $e_{5000}\beta^{4999}$. With no intermediate contact and $|y-z|_\infty>2r$ only the block joining the disjoint balls survives. Each receiving site occurs at most $\mathcal V(r)$ times in the sum of squares. For an emitting ball of radius $u$, $\sum_y\|M_y\|_{\rm HS}^2\le8^2\mathcal V(r)360\mathcal V(u)$. Splitting $k_z^P=E_s k_z+(k_z-E_s k_z)-k_z^o$, Cauchy--Schwarz gives the factor
\begin{align*}
 B(u)={}&192\sqrt{360\mathcal V(u_0)\mathcal V(r)\mathcal V(u)}\\
 &+1024e_7\delta\mathcal V(u_0)\mathcal V(u)
\end{align*}
at radius $u$ for both commutators, orientations and three pin blocks. With $C_*=2.1e_{12} A$ the quadratic error per $X_{29}$ is bounded by
\begin{align*}
 70.4L_{29}^3\{J_o+O[&2\mathcal V(2r) C_*+A'B(s)\\
 &+(e_{-119}+O)B(r)+2\mathcal V(u_0)E\\
 &+16\mathcal V(u_0)e_{13}A\beta/(1-\beta)]\}.
\end{align*}
This is below $1.341e_{-51}$. For the prefactor partition into lengths $L_{29}$ to $1.01L_{29}$. After centering with common pin bras, interior terms count only in their own block and seam terms also in neighboring blocks. At radius $v'=e_{25}$ this gives $(1.01L_{29})^3+12(2v'+1)(3.04L_{29})^2<1.1L_{29}^3$, times eight each for bilinear centering and conversion to translated counts.

\paragraph{Register energy.}
Constant registers allow a sharper gauge charge bound. Undo the ordinary rotations and use the local version of Eq.~\eqref{eq:ang-charge} at fixed masks. Restrict the conjugated charge before adjoining exterior constants. By Eq.~\eqref{eq:prop-halo}, $\mathcal V(6Y)<e_{32}$ centers suffice for $Y=2e_9$. Allowing $7q_b$ on discarded tails gives the bound $2e_{52}$.
For the charge penalty $\lambda\le e_{-168}$ of Sec.~\ref{sec:patch-d} put $D_a=3H_a(H_a+1)(2H_a+1)^2$. Nonconstant inputs reduce the coefficient of $R_{\rm reg}$ by at most
\begin{align*}
 &S_a D_a d_*\,2.001q_b\mathcal V(Y+H_a)/3\\
 &+240\lambda (52e_{13}/e_{86})q_b\mathcal V(e_{14})<.000625\delta .
\end{align*}
Each copy contributes $S_a/6$ in two orders. The second term allows cuts at faces of the charge measurement boxes in Sec.~\ref{sec:patch-e}. We retain $.838\delta$ after all corrections.

Per $X_{29}$ constant inputs or outputs contribute $(128\cdot17^3+250)L_{29}^3$ times $6S_aD_a d_*(2e_{52}+100q_be_{-100})+E$. At fixed flags the contact sum with full collar bounds the angular evolution error by $1000(25L_{29})^3$ times $8\mathcal V(2r)(S_a+e_{-72})O/(1-\beta)+E$. Wider rows contribute $1000\mathcal V(50(u+L_{29}))w$ at radius and norm $(u,w)=(2e_{35},3e_{-169}),(e_{80},e_{-359}),(2e_{136},e_{-545})$ from hopping derivative $e_{30}$, trial replacement error $100 Ae_{-550}$ over radius $3e_{71}$ and exterior restriction.

To compare $X_{29}$ before and after $U_P$, evolve $1-p_\Lambda$ in either direction using only rows contained within $2jr$ of the cube. The result is bounded by the defect projector on this enlarged cube since every row preserves the pins. Successive differences are bounded in absolute value by the next such projector times
\[
 8A(L_{29}+2r)^3\beta^{j-1}/(1-\beta).
\]
Indeed reaching an omitted row requires at least $j$ contacts, and the difference annihilates the pins. Summing over translations, enlargement costs at most $(1+4jr/L_{29})^3$. Enlarge one axis at a time. The covered length along it is a sum over cyclic gaps $d$ between occupied positions of $\min(d,L_{29}+4jr)$, compared to $\min(d,L_{29})$ before enlargement. Start at $j=10$ and sum the differences. The relative loss is $<.0001$.

For site defects we compare $\langle N_{\rm def}\rangle^{1/2}$ on $\psi$ and $U_P\psi$.
This is the $\ell^2$ norm of the vector with entries $(1-p_{\{i\}})\psi$.
Along the rotation its change is bounded by the integrated norm of the vector of commutators with the generator.
Only rows within $r$ of $i$ contribute, and each commutator annihilates the pin on its ball.
Cauchy--Schwarz over overlapping balls and the translated cube estimate above bound the change by
$4\mathcal V(r)A L_{29}^{3/2}\langle X_{29}\rangle^{1/2}$.
On squaring, Young's inequality costs $.004$ relatively on the site term of Eq.~\eqref{eq:band-register} and $500e_{-149}(4\mathcal V(r)A L_{29}^{3/2})^2X_{29}$ additively.
All additive losses, including the quadratic error, sum to $<1.35e_{-51}$ per $X_{29}$.
Even adding $7.60e_{-51}$ for charge motion in Sec.~\ref{sec:patch-e} gives $<1.3e_{-50}$.

Thus in a single frame with all link displacements at most $d_*$, before restoring the residual we have
\[
 \begin{aligned}
 C\ge{}&.999375\gamma P_++1.99e_{-149}N_{\rm def}\\
 &+8e_{-5}\delta X_{29}+.838\delta\,U_P^\dagger R_{\rm reg}U_P .
 \end{aligned}
\]
Here $U_P$ preserves $P_+$ exactly. Only the register test still acts on the rotated input.

\paragraph{Restoring the residual.}
To restore the coupling between pins and defects we follow the vacuum along $\widetilde H_J(s)=\widetilde H_J-(1-s)\widehat J$ with the filter of Sec.~\ref{sec:matter-f} at $\nu=.147\delta$. Denote its generator, remainder and rotation from identity by $F_s,Y_s,Z_s$. On admissible fields we start at $C$ modulo scalars. While the gap exceeds $\nu$, $\partial_s(Z_s^\dagger\widetilde H_J(s)Z_s)=Z_s^\dagger Y_sZ_s$ cannot connect $o_{\rm s}$ to defects. We write $K_J(s)$ for the rotated energy above the pin expectation. Locality holds on all fields.

After conjugating back by $W_{\rm s}$ the perturbation of $H_J$ is at most $g_J=e_{-508}$ per center [Eq.~\eqref{eq:assigned-links}]. We first bound the spread under $H_J$ alone. Treat the quadratic evolution exactly on intervals $e_{-42}$, inserting a phase on positive steps along one axis. The one-body unitary has absolute Taylor sum below two through order $k=500i$ at radius $e_{-21}/k$. For the raw dilation split the first absolute axial moment at maximum displacement $H_{\rm cut}=250$. Through order four the switch varies by $<.31$ at radius $.013$, giving Taylor sum $\le4$ for $Q_0$ at $1/H_{\rm cut}$. Parseval gives $H_{\rm cut}\sqrt{2(2H_{\rm cut}+1)^3}+\sqrt{156/H_{\rm cut}}\,24 H_{\rm cut}^3<e_9$. At $l\ge2$ radius $1/[2000(l+2)]$ bounds the derivative divided by $l!$ by $4\sqrt{312}(l+1)(l+2)[2000(l+2)]^{l+2}$. Thus positive orders sum to $\le1.1e_{-12}/k$. For cutoff length $s_0$ the frequency moment divided by $l!$ is $\le4\sqrt{s_0}(l+2)W_l^{l+1/2}$ by splitting Parseval at $W_l=2000(l+1)$ for polar and $50000(l+1)$ for angular functions. The first polar moment $2e_6$ (split at 1000 through derivative three) gives nonconstant sum $3e_{-6}/k$ on $Q$, geometric ratio $\le.3$ in angular series and generator sum below $e_{20}$. Phase $2\pi/n$ acts by site rotations. Taking $k$ differences bounds the column beyond $w=e_{27}i^2$ by $6 k!(\pi e_{21}k/(2w))^k\le6e^{-800i}$ since $n|\sin(\pi x/n)|\ge2|x|$ to half-period. Remove exterior Majoranas as in Sec.~\ref{sec:matter-f}.

Thus freely evolved angular terms have radii $L_w i^2$, $L_w=2e_{27}$, and norms $\le S_a e^{-500(i-1)}$. Keep $i\le250j$ and weight radii $a$ by $e^{2e_{-28}a/j}$. The first overlap rate is $54\cdot64 L_w^3 S_ae_{-42}e^{.4}<4e_6$. Later rates sum to $<1$ by weights $\le e^{100i}$. Crossing width $2e_{35}j^2$ gives decay exponent $2e_7j$. Summing omitted terms by Duhamel on the restricted support and iterating to time $e_{60}$ gives reach $3e_{137}j^2$ and error $(1+a)^6e^{-65000j}$ at input radius $a$.

We can now include the residual coupling. In this interaction picture the assigned terms fit radius $Rj^6$, $R=e_{139}$. Divide time $e_{60}v^2$ into $v^2$ slices. At $m\ge v$ keep $j\le m$ with weight $e^{54a/(Rm^5)}$. Now $54\cdot64 R^3e_{60}g_J e^{54}<1$ and crossing width $1.55e_{142}m^6$ gives decay exponent $>39000m$. To include path restrictions apply the omitted commutator to the full evolution. In annuli of radius $2.4e_{142}m^8$ short terms miss the localized approximation and radii exceeding one eighth the annulus require index $>m$. Summing leaves error $g_J e^{-24000v}$. Both trial conjugations and the filter tail retain exponent $20000v$ since $.1\sqrt{\nu e_{60}}>31000$.

We need the first three absolute moments of the filter primitive, $\int |t|^j|w(\nu t)|dt\le\mu_j/\nu^{j+1}$, $(\mu_0,\mu_1,\mu_2)=(2.27,7.20,82)$. For $t>0$ integrate $\varphi$ backwards from 288 by Simpson's rule on intervals of length $h=1/24$. Replace sinc factors beyond 32 by $\exp[-t^2(\pi^4/90-\sum_{l\le32}l^{-4})/96]$. Omitted fourth powers divided by 45 give node error $<e_{-10}$. Integrate absolute cubic Hermite basis functions with right endpoint weights $t^j$ and double. Since $\widehat\varphi\ge0$ has support in $[-1,1]$, derivatives are bounded by $\varphi(0)<1/6$. Simpson and interpolation errors total $\le(288/2880+1/384)h^4/6$. The first eight factors give $|w(t)|\le4^8(8!)^2/(8\pi t^8)$ for tails. Including these errors gives $<2.268,7.194,81.948$.

Thus successive restrictions of $F_s,Y_s$ to radii $S j^8$, $S=5e_{142}$, differ by at most $e_{-458} e^{-20000(j-1)},3g_J e^{-20000(j-1)}$, respectively. Also take $S=3e_{149}$ for larger restrictions. At $v\ge8$ weight contacts through $j=v$ by $e^{5000j^8/v^7}$. The first rate is below $e_{-5}$. Enlargements $7e_{143}v^8,4e_{150}v^8$ respectively give decay exponent $>30000v$ for $Z_s$ and error $e^{-17000v}$ per input site. Through four ordered derivatives each insertion costs $e_{5000}j^{100}$ by $e_{500}j^{24}$ overlapping centers, trial derivative $e_{180}$, kernel moments $e_{330}$ and the cutoff bound. Ordered differences at step $e_{-5000}e^{-500(j-1)}$ preserve summability through three using the next derivative. For the initial local tests of Sec.~\ref{sec:patch-e} we differentiate the conjugations of the reset operators, counting contacts starting from their supports. Inserting the derivatives in the outer evolutions then gives $e_{13000k}$ at orders $k=1,2,3$.

\paragraph{Terms crossing the boundary.}
We next combine estimates made in different local gauges. An interaction of greater range crosses more of the translated cube boundaries. We therefore bound $M_1$, the sum of interaction strengths weighted by spatial width per $X_{29}$, after centering with common pin bras as in Sec.~\ref{sec:patch-b}. On the $e_{62}$ lift the flat terms of radius $35e_{21}$ reproduce the fast quadratic within $e_{20+186-550}<e_{-340}$ modulo scalars. Restrict to one pin excitation and average over translations. The resulting polynomial of degree $\le70e_{21}$ has lift error below $e_{-150}$ by rank $360e_{186}$. To transfer locally, trace out sites one by one in any order using normalized trace. Each difference involves only terms touching the removed site, so it can be computed on the lift in matching local order. Allow $e_{-148}$ per center.

The fast symbol has coordinate slopes below 1000. Inside the bond differentiate the joined dispersion. Outside write the unscaled matrix as $D$ with $D^2=E_D^2$, $E_D\ge.14$. The cone rotates by $(1+D A_0/E_D)/\sqrt2$ since its sign traverses the circular arc, and $\|\partial D\|\le2$. Bernstein's inequality thus bounds polynomial slopes between grid points by 2000. Convolve with product Fej\'er kernels at dyadic lengths $m$ through $2^{76}$. Their first absolute moment per axis is below $300/m$, giving error $\le2e_6/m$. Split each difference of range $v'$ into neighboring blocks of side $v'$ or $v'+1$. Its lift is bounded by its norm times the excitation number there. Counting 27 neighbors, 360 modes and the final remainder gives $27\cdot360 L_{29}^3(36+77\cdot32e_6)$.

Weight each argument of the centered form by the square root of its occupied block count. For a created pattern $S$ spanning at most two adjacent blocks per axis use the pin bra on its smallest box $B$. If the output pattern $R$ occupies $m$ blocks, the created part $S=R\cap B$ occupies $k<m$ of them on nonempty input. There are at most $27m$ boxes. Cauchy--Schwarz costs $\sqrt{27}$ each way since $\sum_B1/[m(m-k)]\le27$ and the squared norms of the creation columns sum to at most the squared row norm. If the whole support meets at most two adjacent blocks per axis, the sum is $\le[m+\min(26,2^m-2)]/(2m)<4$ since at most $m$ choices leave one block. This gives factor six including two for the diagonal, justifying the eight above.

For larger patterns split equally over the $k$ occupied anchors, using the pin ball out to the farthest occupied block. For fixed $R$ at most one ball per anchor and $k$ contributes, costing one each way by $\sum_{k=1}^{m-1}1/[k(m-k)]\le1$. Thus 16 suffices overall. For block sides $14e_{22}$ or $14e_{22}+1$, each $L_{29}$-cube meets at most $(L_{29}/(14e_{22})+2)^3$ blocks. At radius $a$ and strength $z$ this gives $640(L_{29}/(14e_{22})+2)^3\mathcal V(50a)a z$ with width $40a$ including reassignment. Use the wider rows above and
\begin{gather*}
 (e_{26},e_{-148}),\quad (e_{25},e_{13}A),\quad(2e_{28},2S_a),\\
 (L_{29},8\mathcal V(2r)S_a A/(1-\beta)+E),\quad (2L_{29},3e_{-72}).
\end{gather*}
Use factor six on the slow row of norm $e_{-35}$ per site with width $29e_{22}$, enlarging blocks by $35e_{21}$ on either side. Expand the filtered derivative to ten contacts, keeping the final evolution exact. Order $j$ has strength $\le6g_J j!(2\mathcal V(2S)e_{-435})^j$ since each further ball must touch a preceding one. Use smaller $S$, radii $1.01(2j+1)S$ through nine, then $1.01e_{155}$. Add $(2.02e_{139},3g_J)$ and $(1.01e_{155},e_{-8100})$ for the initial term and first omitted shells. Filter contributions sum to $<5811e_{94}$ or $<e_{-53}$ without width. Including $e_{100}$ for all tails gives $M_1\le6674e_{99}$.

\paragraph{The complementary vacuum.}
We can now dispense with the assumption of small link potentials. For $q_p\le t_\infty$ test translated cubes of side $h=51e_{159}$ with exterior pins. A centered coordinate tree on a box of side at most $2h$ with collar $h$ sweeps at most $6h$ plaquettes per link, keeping displacements within $d_*$. Retrace each collared coordinate interval, then hold its first point fixed for the rest of the period. Pull back links, using inverses on reversed edges and identity on collapsed ones. Each plaquette is unchanged up to orientation and conjugation or trivial, preserving the bound.

Let $E_D$ set the exterior of $D$ to pins. Put $T=h^{-3}\sum_\Lambda E_\Lambda$ over test cubes. To estimate $(1-T)K_J(s)$ in local gauges, partition into blocks of side $h$ to $2h$ and telescope with $E_{D_i}-E_{D_{i+1}}$ for successive block suffixes $D_i$. These maps commute with $T$, and the difference kills terms missing the removed block. Use one completed chart per block. Before regrouping, center with common bras. Rows touching the block agree by covariance if their enlarged radius including paths is below $h/4$. Shells reaching the collar cost $<e_{-100}X_{29}$ even counting all touched blocks, by the decay above. On each chart a centered term of width $d<h/4$ costs at most $12d/h$ times its local form bound under $1-T$, counting partial intersections and lost full inclusions. Pin compression only lowers occupation counts. Two suffix terms and at most $27$ neighboring charts per counted block fit $4000M_1/h<6e_{-55}$ per $X_{29}$.

In $T K_J(s)$ the nonempty tests dominate $P_+$ and $X_{29}$ retains $(1-L_{29}/h)^3$. The reserve from Eq.~\eqref{eq:band-register}, still $8e_{-5}\delta$ per $X_{29}$ after the link comparison, covers crossings and the centered derivative. Thus at $s=0$ and until first loss of gap $\nu$ anywhere on the compact set $q_p\le t_\infty$,
\begin{equation}
 K_J(s)\ge .99875\gamma P_++10^{-149}N_{\rm def}.
 \label{eq:band-pin}
\end{equation}
Since $.99875\gamma>\nu$, continuation reaches $s=1$. $W_{\rm s}Z_1$ prepares the joined vacuum on admissible fields and is defined everywhere. Section~\ref{sec:patch-e} uses the register and cube bounds before boundary losses. It remains to discard the reflection. The join acts entirely within the free patch. A degeneracy or lower excitation outside it in either copy would persist in the joined system. Thus for $n\ge10^{174}$ at admissible links the complement has a unique vacuum and gap $\ge.99875\gamma$.

\subsection{The cost of rough fields and unscreened charge}\label{sec:patch-d}

Restoring a reference singlet locally can transfer charge to the auxiliary copy. We must limit the energy the original system saves by violating Gauss's law. Let $E_0$ and $E_{\rm kin}$ be the minima of $aH$ with and without Gauss's law, respectively. On the refinement sequence we bound their difference directly. At fixed coupling a volume-dependent error in that comparison could eventually exceed the mirror gap.

For $\mathrm{SU}(5)$ at large volume Sec.~\ref{sec:patch-e} uses two local bounds. Equation~\eqref{eq:unrestricted-charge} limits the saving per unit charge. We screen center charge with light fermions. For the remaining charge, a high cost of screening would suppress both members of a canonically conjugate pair of soft gauge modes, contradicting their commutator. We then lower the energy coefficient on a specified link or plaquette and bound the drop in the minimum. This gives Eq.~\eqref{eq:band-rough}, which controls rare large fields throughout the physical band.

\paragraph{The eleven lattices.}
For either group on the sequence~\eqref{eq:compact-mesh}, the magnetic energy confines the comparison to nearly flat links. Subtract the identity-link matter vacuum energy and $Z/n$ as in Eq.~\eqref{eq:compact-H}. Write $V=n^3$, $q^2=\sum_p q_p^2$ and $s=50\sqrt V x$. By Sec.~\ref{sec:patch-e} the matter energy is at least $-10^{-100}$ for $q\le s$, and with magnetic energy included at least $q^2/(2x^2)-10^{-100}$ globally. For $q\le s$ the same section bounds the squared change in logarithms needed to make the three periods commute by $31\cdot18.5\sqrt n s<v_0^2$, $v_0=180n\sqrt x$. Placing them on three seams costs at most $3n^2v_0$. Including the path error $100ns$ per link, the sum of operator distances to flat links in this gauge is below $4n^2v_0$.

The main cost to recover before Gauss projection is the extensive transverse zero-point energy. We need accuracy better than $1/n$ and obtain
\begin{align}
 n E_{\rm kin}\ge{}&-4\cdot10^4 n^3v_0-10^{40}n^4x^{2/3}\nonumber\\
 &-10^{26}/n^2-n10^{-100}.
 \label{eq:short-unprojected}
\end{align}
Partition with the sine and cosine of an angle rising linearly from zero to $\pi/2$ on $s/2\le q\le s$. Outside ($q\ge s/2$), matter and magnetic energy together exceed $Z/n\le144V$. Four incidences per face and per edge give $|\nabla q|^2<10^6$, so localization costs less than $10^{26}/n^2$ in box units.

Inside, the gauge energy is $(\|D\psi\|^2+\|B\psi\|^2)/2$. In factor $f$, $D$ weights left derivatives by $\sqrt{e_f}$ and $B$ weights plaquette components by its reciprocal. For $\mathrm{SU}(5)$ use $1-U_p$ with the real Frobenius metric divided by five. For the subgroup append $1-\det U_{p,(2)}$ from the weak block as a sixth diagonal entry and divide by six. Projection onto the traceless complex parts of the two blocks and their orthogonal complement reproduces the three magnetic terms.

Completing the square with a constant contraction $C$ gives a lower bound $\langle\sum_{ij}C_{ij}J_{ij}\rangle_\psi/2$, $J_{ij}=D_iB_j$, by expanding $\|D\psi+C B\psi\|^2$ and integrating by parts. The pointwise optimum is half the singular value sum of $J$. We shall localize the state so that a single $C$ comes close to this optimum throughout its support. At flat links the singular values give two transverse frequencies per momentum and gauge weight, shifted by the commuting periods. Their sum is least at identity, where half the sum is $Z/n$. Indeed $\exp[-2t(1-\cos k)]$ has nonnegative Fourier coefficients, so the heat trace is largest at zero shift. Integrate the trace difference against $t^{-3/2}/(2\sqrt\pi)$.

Moving one link by $d$ changes the singular sum by at most $9216d$, giving the first error. Telescoping counts four faces, 96 derivatives per face, four placements, weight ratio below two and determinant factor three. To keep $C$ constant, partition each real matrix entry with sines and cosines at spacing $t=x^{2/3}$ and optimize once per cell. Each link moves by at most $20t$. Twice the variation and the localization cost $\le72Vx^2\cdot6(\pi/2t)^2$ in lattice units fit the second error.

For the upper bound take the physical trial of Sec.~\ref{sec:band-d} with filled negative Weyl levels, transverse vacuum and constant potentials localized near zero. The map to the lattice needs only the fixed-link comparison and the lower bound above. Thus $nE_0\le10^{-100}+n^{-.30}$ independently of mirror exclusion with dynamical links. We obtain
\begin{equation}
 0\le n(E_0-E_{\rm kin})<10^{-12}
 <0.00049\,n\gamma ,
 \label{eq:band-pregauss}
\end{equation}
with the largest combined error $<8.55\times10^{-13}$ at $n=1024n_b$. At fixed coupling Sec.~\ref{sec:patch-e} uses separate whole-box trials for $n<10^{174}$.

\paragraph{Charge at large volume.}
To obtain the first local bound we penalize each violation of Gauss's law. We work with $\mathrm{SU}(5)$ at $y=\log_{10}n\ge174$, $g=g_0=10^{-G}$, $G\ge424$.

To probe local fluctuations we also lower individual field energies. Let $p_e=g^2 E_e$, with $E_e$ the generators of left translations orthonormal in the $\operatorname{tr}/5$ metric. Write $H_i$ for $aH$ minus a list $i$ of up to fifty terms $\lambda F^2/g^2$, allowing repeats, with $F=|p_e|$ or $q_p$. The coefficient $c_e$ of $|p_e|^2/(2g^2)$ lies in $[.1-100\lambda,.1]$. Let $T_z$ generate joint matter and link rotations at $z$, with traceless dominant weight $\nu_z$. For $I_z$ indicating nontrivial action of the $\mathbb Z_5$ center and $d(\nu)=\sum_j(\nu_j)_+$ take
\begin{equation}
 \mathcal P=\lambda\sum_z(1.5d(\nu_z)+101I_z),\quad
 \lambda=609/A .
 \label{eq:charge-cost}
\end{equation}
In this subsection $A=7656\times10^{167}$ is the screening length in lattice steps. Since $d$ is the largest sorted partial sum, tensoring with $\sigma$ changes it by at most $d(\sigma)$ by weight dominance and duality. An adjoint costs at most $1.5\lambda$. Also $2d\le\sqrt5|\nu|\le L_\nu$, where $L_\nu=|T_z|$ and $L_\nu^2=5\nu\cdot[\nu+2(2,1,0,-1,-2)]$.

If $H_i+\mathcal P$ has a singlet at its unrestricted minimum $E_*$, then $E_*$ equals the physical minimum $E_i$ of $H_i$ and
\begin{equation}
 H_i-E_i\ge-\mathcal P\ge-102\lambda\sum_z|T_z|.
 \label{eq:unrestricted-charge}
\end{equation}
We exclude charged minima by screening the charge for less than the penalty. An adjoint gauge field carries no center charge. We therefore transport charge to a weak-field region and use light fermions to screen its center charge. Long-wavelength gauge modes suffice for the rest.

\paragraph{Finding a region of weak fields.}
Increasing the search radius lowers the cost of matching boundary fields but raises the transport cost. We balance them with
\[
 Y=\max(G/2+11.2,2G/3-84),\qquad r=2\lceil10^Y/2\rceil .
\]
Let $K_j$ be the gauge terms of $H_i$ times $g^2$, and $H_z(l)$ their expected sum within maximum distance $l$ of $z$ in a minimizing multiplet. Search a cube of radius $s=\lfloor.48r\rfloor$ for $n>3r$, $\lfloor.48n\rfloor$ otherwise, reduced to $\lfloor.425n\rfloor$ for $n<50\cdot10^{177}$. On every translate we obtain $H_z(s)/(2s+1)^3\le cg^2$, with $c=500$, or 297 in the last case.

First bound the scaled gauge energy on the torus. Take radial tent amplitudes of radius $g$ at identity on each link divided by the square root of the Haar density. Gauge average the probability and take its square root. Cauchy's inequality and radial integration bound the derivative norm by $19/g$ ($\sqrt{325}/g$ in flat coordinates). Mean link attenuation $\le g^2/2$ increases $\langle q_p^2/5\rangle$ by at most $4g^2$.

On tiles of side $T=10^{83}$ transport the singlet filling of negative internal axial levels at identity along a coordinate tree. Each extra link sweeps $\le2T+2$ faces. With hop sum 6500 and range $<10^{53}$ the error per site on either side of the tile minimum is $\le10^{145}$ times the largest chord. After scaling, Young's inequality absorbs this into $10^{-40}$ of the face energy plus $10^{330}T^3g^4$. For filled projector $P$ the tree generator $B$ has mean zero and variance $\operatorname{tr}PB(1-P)B\le\operatorname{tr}B^2$, costing $<10^6Tg^4$ for paths of length $\le3T$ and 180 components. Bounding remaining interactions ($10^{-20}$ per site), deleted hops within $10^{76}$ of walls and incomplete tiles in norm gives a total below $[3(.1001\cdot19^2+5.05\cdot4)+11]n^3g^2<181 n^3g^2$.

For $n\le3r$ divide by the search volume. For $n>3r$ the whole-torus bound no longer suffices. Replace the matter in a cube of radius $l$ by the tile trial, matching the gauge fields at its boundary as in the paragraph on replacing a cube below. This first use of Eq.~\eqref{eq:field-cut} requires only minimality with the charge penalty, so it applies before we establish that the minimizer is physical. Use $R_l=2\lceil.51l\rceil$, $U_*=\max(1,G/575)$, boundary scale $b_s=\lfloor10^{-12}r/U_*\rfloor$, $\eta=10^{-\rho}$, $\rho=(2G+168)/3$, $C=3.35\times10^9 U_*$, $C_m=6\times10^9 U_*$ and $D_f=7\times10^5$. Double the $10^{-20}$ term and replace $5.52,220000$ by $5.5752,2940$. Indeed $Cb_s/R_l<.007$ gives bulk coefficient $28(.1001\cdot19^2+5.05\cdot4)+.552\cdot10.1\cdot.007\cdot8800+1010<2940$.

Average cuts from $.501r$ to $\min(r,.32n)$ with ratio $e^{-1/(.003r)}$ as below. Outside the core the boundary strip uses $<1.001[.591(1.25C+10^7)+160D_f]10^{-12}/(.003U_*)<.866$ of the recovered energy. Comparison to $1.021(.502+.003u)$ for mean-one exponential $u$ bounds the second and third moments of $R_l/r$ by $.27,.138$. Splitting at $G=571.2,575$ gives $4Y-2G\ge44.8+4\log_{10} U_*$, $Y+2\rho-2G\ge28$, $2G-3Y\ge178.4$ and $\rho-Y>115$. Thus $r^4g^2$ absorbs $U_*^4$ in the interpolation cost. Dividing by $(.959r)^3$ gives less than $500g^2$.

\paragraph{Center charge.}
Suppose a minimizer carries center charge at $z$. To screen it we need an endpoint $u$ with little field energy on scale $A$. Put $\ell^2=10^4A^3g^2$, $L_u=\ell^2+\sum_j W(d(j,u)/A)K_j$, with $d(j,u)$ the maximum distance from the origin of term $j$ to $u$ and $W(t)=e^{-5(t-2.1)_++4(t-3.3)_+}$. Shells of size $24j^2+2$ give $\sum_x W(d(x,u)/A)\le101A^3$ over site displacements. Averaging over $u$ in the search cube about $z$ and using the bound on every translate gives mean $\langle L_u\rangle/\ell^2\le1+101c/10^4$. Excluding $21A$ around modified terms removes fractions $\le.005,.297$ for $c=500,297$ respectively since $280A<n$.

To control paths to the screening fermions, let $h_e$ be the probability a coordinate path from $u$ to uniform $w$ within $2A$ uses $e$. Then $Z_u=L_u+A10^{60}\sum h_eK_e$ adds mean $<10^{-106}\ell^2$ since $\sum h_e\le6A$. Choose allowed $u\ne z$ with $\langle Z_u\rangle\le6.1\ell^2$.

To move the center charge without paying for a particular color orientation, transport from $z$ to $u$ in the exterior power of $\mathbf5$ canceling the center charge at $z$, mixing all matrix entries with inverse-dimension weight. Tracelessness cancels the linear kinetic term. Casimir $\le36$, path length $\le3W_s$ with $W_s=2s+1$ and $d\le6/5$ cost $<.001\lambda$ plus $3.6\lambda$ in weight length. Even with weight factor $10^{116}$, $\sqrt{\langle Z_u\rangle}$ rises by $<10^{-9}\ell$. Waiving the center penalty at $u$ thus gives $\min(H_i+\mathcal P-101\lambda I_u+1.5\lambda Z_u/\ell^2)<E_*-88\lambda$. Its minimizing multiplet $\Psi_c$ must carry center charge at $u$, with $\langle Z_u\rangle<8.67\ell^2$.

Use one spin component of the light $\overline{\mathbf5}$ in a normalized product of tents $(1-|j|/D)_+$ in offsets $j$ from $w$, $D=2^{559}$. Transport to $w$ then $u$ with antiperiodic signs. We can either create $a$ colors or annihilate $5-a$. The two operators carry the same center charge. Choose $1\le a\le4$ to cancel that of $\Psi_c$. Summing over both sets of subsets avoids Pauli blocking since the summed squared norm at occupation $o$ is $\binom{5-o}a+\binom o{5-a}\ge1$. Differentiation costs $\sqrt{\binom5a(a^2+(5-a)^2)}<12$ locally and $\sqrt{10\cdot36}<19$ on the common leg, where Cauchy gives $\sum h_e\|p_e\Psi_c\|\le13.2\ell\sqrt{6\cdot10^{-60}}$.

In the side-$2D$ cube join lower corners to their dyadic parents then to $w$. Summing over dyadic sides $d$ bounds the derivative count in norm by $3D+\sum_d3d(2D/d)^{3/2}<30D^{3/2}$. Averaging over $w$ bounds the energy at each fixed offset by $8.67\ell^2/(4A+1)^3$, hence rms momentum and plaquette chord by $166g,37g$. Neighboring paths meeting first at side $2d$ differ by $\le12d^2$ faces on planes of tent mass $\le1.5/d$. Summing squares gives frame error $582D^{3/2}g$. The axial symbol acting on $\mathrm L$ vanishes at zero with slope norm $\le1$ (Sec.~\ref{sec:prop}). Apply $|k|\le(\pi/2)|e^{ik}-1|$ to the spectrum of the covariant one-step translation along each axis, including its boundary sign. This bounds the cost of all hops on that axis by $\pi/2$ times the one-step difference. Including the tent gradient $<1.74/D$, returning to $H_i+\mathcal P$ costs at most
\begin{align*}
 &.101\cdot12\cdot5\cdot166\cdot30D^{3/2}g\\
 &+1.571\cdot36(582D^{3/2}g+1.74/D)\\
 &+10^{-27}\ell+10^{550}g^2+1.8\lambda<88\lambda ,
\end{align*}
including second derivatives and weight length. This contradicts the definition of $E_*$.

\paragraph{Screening a center-neutral representation.}
Any remaining charge at $z$ has nonzero integral weight $\nu$. An external adjoint can lower $d(\nu)$ by one, saving $1.5\lambda$. Move one unit from the last maximum to the first minimum by adding then deleting a Young diagram box. We transport this adjoint to an allowed $u$ with $\langle L_u\rangle\le6.25\ell^2$. The mean bound leaves more than $1/40$ of sites eligible.

Transport along a long path would be costly if we bounded the kinetic cross term separately on every link. Averaging the first steps will let us use the sum of outgoing momenta. We first bound this sum at an arbitrary site. Take $\omega$ with Dynkin components $\lfloor(\nu_j-\nu_{j+1})/24\rfloor$. Transport $\omega^*$ one step in the $\nu-\omega$ channel then trace it out, choosing incident links with probabilities $1/(c_e S)$, $S=\sum1/c_e\le61$. The weights cancel $c_e$, leaving $T_z$ minus matter charge of length $\le10^{126}$. Minimality gives
\[
 0\le250\lambda+\frac{g^2}{2S}(5L_\omega^2+L_{\nu-\omega}^2
 -L_\nu^2+2\cdot10^{126}L_\omega).
\]
The channel exists since $\nu$ is the highest weight in $(\nu-\omega)\otimes\omega$. Six squared derivatives contribute $6L_\omega^2$. The cross term with the joint charge contributes $L_{\nu-\omega}^2-L_\nu^2-L_\omega^2$, leaving the factor five. Rounding costs below ten in scaled Euclidean length, so $250-2\cdot101$ covers length changes. Thus $L_\omega,L_{\nu-\omega}$ are bounded by $1/24,23/24$ times $U=\sqrt5|\nu|$ plus 18. For $U\ge10^{265}$ the bracket is below $-.07U^2$. Hence the outgoing scaled momentum sum has norm $\le700g\sqrt\lambda+10^{268}g^2$.

To spread the flux we use two stages of transport. A random walk first spreads a point source over many sites. A flow then takes this distribution to the eligible endpoints. Start the walk from $z$ for $N=8\cdot10^{335}$ steps with probability $.005/c_e$ per incident link, otherwise waiting, stopping at radius $5\cdot10^{172}$. Set $S_w=.125\cdot10^{168}$ and $m=445\cdot10^{-90}$. Since $g^2W_s^3\le27.1\times10^{-178.4}$, the torus and cube bounds give search energy $\le m^2$. On the covering lattice before stopping the squared $\ell^2$ norm $v$ of the walk law falls by at least $.06v^{5/3}$ per step. Indeed the lazy symmetric transition $P$ satisfies $1-P^2\ge1-P$, each link probability is $\ge.05$ and at least half the Fourier mass lies outside the cube of volume fraction $v/2$. Expanding $P^j$ in Chebyshev polynomials of $P$ bounds the exit probability by the tail for a sum of unbiased signs, summed over boundary sites and times. Including stops, Cauchy at the midpoint bounds each endpoint probability by $(50/N)^{3/2}+10^{-3000}<S_w^{-3}$.

To end uniformly on eligible sites solve the Neumann problem on the search cube with source the walk distribution minus the target. Decompose the gradient flow into downhill paths. On side $W_s$ cosine modes of maximum index $j$ have squared amplitude $\le8/W_s^3$ and eigenvalue $\ge4j^2/W_s^2$. Splitting at $D_0=\lceil.45W_s/S_w\rceil$ bounds the squared flow from the walk to uniform by $6.06D_0/W_s+W_s^2/(4D_0^2S_w^3)<4/S_w$. The target relative to uniform costs $\le40/(4W_s)$, so mean edge counts on this last leg have norm $\le2.1/\sqrt{S_w}$. In the kinetic cross term later steps cancel by unitarity, leaving the signed outgoing sum at each walk step. Thus transport costs at most
\begin{align*}
 &.04N(700g\sqrt\lambda+10^{268}g^2)\\
 &+.317\cdot8\cdot1.42m\cdot2.1/\sqrt{S_w}\\
 &+50g^2(N^2+W_s^3)<.020\lambda .
\end{align*}
The quadratic term uses the sum of squared traversals $\le2(N^2+W_s^3)$. Also $\sqrt{\langle L_u\rangle}$ rises by $\le10^{12}g^2(N+W_s^{3/2})<10^{-9}\ell$. With $\mu=.015\lambda/\ell^2$ and penalty $\mathcal P_{\rm ext}$ on joint charges including the adjoint, some endpoint therefore gives
\begin{align}
 E_{\rm ext}&=\min(H_i+\mu L_u+\mathcal P_{\rm ext})\nonumber\\
 &\le E_*-(1.5-.020-.015\cdot6.26)\lambda .
 \label{eq:adjoint-transport}
\end{align}

\paragraph{Soft gauge modes.}
By Eq.~\eqref{eq:adjoint-transport}, replacing the external adjoint by a gauge excitation would cost at least $11\lambda/8$. A time average that suppresses energies above this gap should therefore suppress both the electric and magnetic fields, even for waves of wavelength $A$. We show that this contradicts their canonical commutators. We use many waves because contraction with the external color can cancel the signal of an individual mode.

Let $\Psi$ minimize the enlarged Hamiltonian, $K$ be its shift by $-E_{\rm ext}$, $\pi_*$ the penalty on this multiplet and $H_L=L_u/\ell^2$. Then $K\ge0$ and $K\Psi=0$. Removing the adjoint changes the penalty by at most $1.5\lambda$, so $AK\ge9.135H_L-609/8$ in the joint representation sector of $\Psi$. Contracting an adjoint field transported to $u$ with the external index intertwines rotations. The original penalty on the output is thus $\pi_*$. On this sector alone the contracted Hamiltonian $H_g$, including matter, satisfies
\[
 H_g=H_i+\mu L_u+\pi_*-E_{\rm ext}\ge\Delta+\mu L_u,\quad
 \Delta=11\lambda/8 .
\]
Write $B_p$ for the traceless part of $(U_p-U_p^\dagger)/(2i)$ and $Z=(\sqrt{10}B,p/\sqrt{10})$. Restrict the free curl to the cube of radius $2A$ with adjoint block $-d^*$, including omitted boundary terms in the error. Transport from the origin of each face or link $h$ to $u$ via a uniform site in the cube of radius $.64A$ about $u$. Divide each straight leg into $3A$ equal intervals, round to nearest sites with a common tie rule and update the axes in the same order. Neighboring starting points can then use the same intermediate site, so their paths coincide on the last leg. For averaged adjoint transport $F_h$ and external color $a$ set $Y_h=\sum_a(F_h Z_h)_a\Psi_a$. The four link derivatives and magnetic force give
$iH_gY=DY+\mathcal E$, with $DY=(dY_p,-d^*Y_B)$ the free Maxwell generator and $d$ the lattice curl. Transport derivatives, plaquette corrections, $\mu$ terms and matter current enter $\mathcal E$.

Write $H_{\rm dyn}=H_i+\mu L_u$, $\dot O=i[H_{\rm dyn},O]$
and $O_{ha}=(F_hZ_h)_a$. Since the penalties agree and
$K\Psi=0$, the error is
\[
 \mathcal E_h=\sum_a\big[\dot O_{ha}-(D O_{\cdot a})_h\big]\Psi_a .
\]
For an electric row $e$ take $p_e=-ig^2\partial_e$,
where $\partial_e$ differentiates $U_e\mapsto e^{itT}U_e$
along the 24 orthonormal generators $T$. Set
$J_e=\partial_e H_{\rm m}$ for the matter Hamiltonian in lattice
units. For each face $f$ incident on $e$ let $\epsilon_{fe}$
be the curl sign and $R_{fe}$ transport the tangent to the face
origin. For $U_f=ab c^\dagger d^\dagger$ with positive links $a,b,c,d$, the four insertions
in order are
\[
 iT U_f,\quad i(\operatorname{Ad}_a T) U_f,\quad
 -iU_f(\operatorname{Ad}_d T),\quad -iU_f T .
\]
Thus $\partial_e q_f^2=10\epsilon_{fe}R_{fe}^* B_f$.
Since the endpoint avoids all modified terms, on the $2.1A$ plateau the gauge coefficients acquire the common
factor $\kappa=1+\mu g^2$. For a matrix $R$ depending only on the links there,
\[
 \dot R=\frac{\kappa}{20}\sum_{l,b}
       \{p_l^b,\partial_l^b R\}
\]
with $l,b$ running over links and generators. In particular
this differentiates the transport $F_e$. Writing $\mathcal C$
for the radius-$2A$ cube, the row before contraction is
\begin{align*}
 \dot O_e-(D O)_e={}&\dot F_e Z_e
       -\frac{g^2}{\sqrt{10}} F_e J_e\\
 &-\sum_{f\ni e}\epsilon_{fe}
  \big(\kappa F_e R_{fe}^*-\mathbf1_{f\in\mathcal C}F_f\big)Z_f .
\end{align*}
The sign follows from $i[V,p_e]=-g^2\partial_e V$ for a
multiplication potential $V$. A missing face leaves the full
force at the boundary. In a magnetic row the same four
insertions give the curl of $p/\sqrt{10}$ after transporting
the tangents, plus terms containing $U_f-1$ and the correction
from $\kappa-1$.

To suppress frequencies above $\Delta$ while retaining soft modes, average over signed times $t$. Take $t$ to be the integral of a velocity initially $\pm1$ with equal probability, reversing at rate $\Delta$ over $T=1.30A$, conditioned on an even number of reversals. The two-state exponential gives
$m(\omega)=\mathbb E e^{i\omega t}=\cosh(T\sqrt{\Delta^2-\omega^2})/\cosh(T\Delta)$.

At each of the 27 sites $\{0,\pm.43A\}^3$ relative to $u$, take one profile for each of the three face orientations. Sample at face centers, using the normalized product of $(1-\zeta^2)_+^3$ in each coordinate $\zeta$ measured from the site in units of $b=.21A$. Reflection in the coordinate planes through the site separates the three orientations, and profiles at different sites have disjoint supports even after two differences. Summing the polynomials gives on their span $\|d^*f\|\ge1.95\sqrt2\|f\|/b$, $\|dd^*f\|\le4.45\|d^*f\|/b$. Since $\mathbb E t^2<T/\Delta$, $1-\cos v\le v^2/2$ preserves at least $1-(4.45/b)^2T/(2\Delta)>.64$ of the curl overlap. Rotate the 81 profiles to diagonalize the Gram matrix of the filtered curls $d^*m(\sqrt{dd^*})f$. Their singular values satisfy $\sigma_j>8.4/A$.

\paragraph{Comparison to canonical pairs.}
A quantum of wavelength $A$ has field amplitude of order $g/\sqrt A$ in a normalized mode. Even a weak background can be much larger. We separate the resulting oscillator displacements from the errors in the free evolution.

For a rotated initial face profile $f_j^0$ put $\sigma_0=\|d^* f_j^0\|$ and
\[
 f_j=m(\sqrt{dd^*}) f_j^0,\qquad
 k_j=d^*f_j/\sigma_j .
\]
Test the magnetic and electric fields with $f_j^0$ and $d^*f_j^0/\sigma_j$, respectively. The second has norm $\sigma_0/\sigma_j\le1/.64$. By evenness of the time distribution the free averages give $f_j$ and $k_j$. For either initial row $r$, integrating the derivative of $e^{i(t-s)H_g}r e^{sD}Y$ gives
\begin{align*}
 m(H_g)rY={}&r\,\mathbb E_t e^{tD}Y\\
 &+\mathbb E_t\int_0^t e^{i(t-s)H_g}r e^{sD}\mathcal E\,ds .
\end{align*}
The gap suppresses the left side below $10^{-6}$ in units $g/\sqrt A$, used throughout this comparison. Indeed the weights in $L_u$ equal one on the initial support. Cauchy's inequality over 24 colors and $\langle H_L\rangle\le609/(8\cdot9.135)$ give $\|rY\|\le2000\ell$. Now $|m(\omega)|\le\operatorname{sech}(T\Delta)<10^{-467}$ for $\omega\ge\Delta$, and $\ell/g=100A^{3/2}$ independently of $g$.

\paragraph{A simultaneous measurement.}
To test all 81 pairs on one state we resolve the background while retaining the oscillator coordinates as operators. On each link in the cube of radius $2.1A$ about $u$ write $U=\exp(i\alpha)Z^0$, $P_\alpha=-ig^2\partial_\alpha$. Multiply the wave function by real windows in $\alpha$ normalized in Haar measure and by the square root of the Haar density. Right invariance preserves the squared norm integrated over centers $Z^0$ and flat $\alpha$. In each real coordinate convolve $(1-t^2)_+^4$ with 78 equal uniform intervals of total half-width $.001$ and rescale to unit support. Use width $10^{1.05}g\sqrt A$, enlarged by $10^{26}$ within $10^{62}$ of $u$. For adjoint transport $R$ from the intermediate vertex to $u$, rotate the input's external color by $\exp(-\mathbb E[R'R^*])$ to align the frames, with $R'$ the derivative along $\exp(it\alpha)Z^0$ at zero. Contracted outputs lack this index.

To limit the disturbance of the soft coordinates we use a broad momentum window in their conjugate directions. Let $S$ transport color to $u$ along a fixed coordinate tree at $Z^0$. Orthogonality of $S$ and orthonormality of the $k_j$ give $81\cdot24$ orthonormal rows $k_j S$. Let $\Pi$ project onto them and $C=D_B(Z^0)(1-\Pi)$ with $D_B$ the left derivative of $B$. Multiply in Fourier space by a Gaussian amplitude in $P_\alpha-\xi$ whose square is a probability density of covariance
\begin{align*}
 \Sigma={}&d_0^2\Pi+d_1^2(1-\Pi)+g^2 C^*C\\
 &+g^2\min(\theta^2,\theta^{-2} C^*C),\\
 (d_0,d_1)={}&(10^5,10^{-28})g/\sqrt A,\quad\theta=10^{-38}.
\end{align*}
Transforming back and integrating the squared norm over $\xi$ gives an isometry by Plancherel. Write $v$ for the image of $\Psi$. At fixed labels $Z^0,\xi,(1-\Pi)\alpha$ each fiber retains the operators
\[
 Q_j=\sqrt{10\sigma_j}\, k_j S \alpha/g,\qquad
 P_j=k_j S P_\alpha/(g\sqrt{10\sigma_j}).
\]
They satisfy $[Q_{ja},P_{lb}]=i\delta_{jl}\delta_{ab}$. To linear order we compare the two measured rows with
\begin{align*}
 &g\sqrt{\sigma_j} Q_j+
 \sqrt{10}f_j F(Z^0)[B(Z^0)+C\alpha],\\
 &g\sqrt{\sigma_j} P_j+
 k_j[F(Z^0)-S]\xi/\sqrt{10}.
\end{align*}
The second terms are constant within each fiber since $C\Pi=0$.

In nonlinear terms evaluate transport at $Z^0$ and replace $(B,p)$ by $(B(Z^0)+C\alpha,\xi)$, omitting the oscillator part. The measurement itself contributes fluctuations to products of fields. In Fourier variables $p,\kappa'=p-\xi$ appending the Gaussian adds $ig^2C\partial_{\kappa'}$ and $-\kappa'$ to magnetic and electric components. Sum over disjoint partial pairings. For each pair insert minus its ordered contraction. In magnetic--magnetic, electric--electric, magnetic--electric and electric--magnetic order the contractions themselves are
\[
 g^4 C\Sigma^{-1} C^*/4,\quad\Sigma,\quad
 -ig^2C/2,\quad ig^2C^*/2 .
\]
Projection onto the Gaussian then recovers the ordered product of $B(Z^0)+C\alpha,P_\alpha$. Its orthogonal complement contributes to the error.

\paragraph{Interaction estimate.}
The free time average leaves the soft waves intact up to the filter factors computed above. We must show that interactions cannot cancel their quantum fluctuations. To iterate the Duhamel identity, keep all transports to the left of the ordered fields. For $m$ factors put
\[
 \mathcal O=(F_1\otimes\cdots\otimes F_m) Z_1\cdots Z_m,
 \quad D^{(m)}=\sum_{j=1}^m D_j ,
\]
where subscripts label positions and $D_j$ acts on the $j$th
spatial and field index. With $\mathcal F$ the tensor of
transports and $Z_{<j},Z_{>j}$ the two ordered subproducts,
the new source before color contractions is
\begin{align*}
 \dot{\mathcal O}-D^{(m)}\mathcal O
 ={}&\dot{\mathcal F} Z_1\cdots Z_m\\
 &+\sum_{j=1}^m\big(\mathcal F Z_{<j}\dot Z_j Z_{>j}
                   -D_j\mathcal O\big).
\end{align*}
Expand $\dot{\mathcal F}$ one factor at a time. In moving a
multiplier $R$ to the left use
$p_l^b R=R p_l^b-ig^2\partial_l^b R$, including hits on
later transports or the current. A derivative of the common
leg to $u$ can insert a momentum. At the next step the
current can act on the original field or the new one.
Telescope plaquettes across strips between neighboring paths.
For $C_p=U_p-1$ unitarity and determinant one give
\[
 C_p=iB_p-\tfrac12 C_p^\dagger C_p
 -\tfrac i5\,1\,{\rm Im}\sum_{r=2}^5 e_r(C_p)
\]
with $e_r$ the coefficient of $t^r$ in $\det(1+tC_p)$. Repeated substitution separates degrees without restricting field strength. At each step retain terms adding $i=1,\ldots,\min(8,82-m)$ fields, called vertices below. In a remainder that first exceeds this range, at most three surplus chords from a degree-five substitution can be left as bounded multipliers. Stop also at a matter current, a lower-degree commutator or a correction proportional to $\mu$. Each free term now acts directly on $\Psi$. Its measured product of labels, with the ordered subtractions, adds to the corresponding displacement. Only the errors in these replacements need be small.

For each profile average the two error norms, integrating over all labels inside each squared norm. Counting fields just before a current appears gives bounds in units $g/\sqrt A$ of $.051$, $.182$, $.299$ and $.129$ for degrees 1, 2, 3--4 and 5--82, respectively. Measurement costs less than $.047$, all remaining errors together less than $.001$.

\paragraph{Matter current.}
To bound a current between states of controlled local energy, test the contracted output against $\eta$ and integrate the interacting propagator by parts. This gives a common bra for all colors, with $\Phi=(837/A)H_g^{-1}e^{-isH_g}\eta$, $\|\eta\|\le1$. Since $\Delta>837/A$, $\|\Phi\|\le1$ and $\langle\Phi,H_g\Phi\rangle\le837/A$. Handle the atoms at $\pm T$ before expanding the integral.
Their total mass is $\operatorname{sech}(T\Delta)$, and the difference of the two endpoint vectors costs $\le4000\ell$ by unitarity. The continuous time density $w$ decreases for positive time. At $2j\ge2$ reversals, alternate spacings give a symmetrized beta density proportional to $(1-t^2/T^2)^{j-1}$. Integration by parts on $[s,T]$ costs $2w(s)$ including endpoints, at most two after integration and reflection.

We first need a uniform bound on one component of $J_e$.
At fixed activation flags Eqs.~\eqref{eq:mat-strength}
and~\eqref{eq:prop-halo} give strength $6\cdot236001\delta$
per center through radius $h_a=1037000010$ and a remainder
below $10^{-310}$ through $r_H$. For radius $b$ at most
$N(b)=3b(2b+1)^3$ path steps can use a given link after
summing centers, since the offset and step fix the center.
An insertion costs $\le100q_b$ by the register degree.
Allowing both path senses gives
\begin{align*}
 \|J_e^a\|\le{}&10^6q_b[6\cdot236001\delta N(h_a)
              +10^{-310}N(r_H)]\\
 &+10^{60}<10^{134}.
\end{align*}
The last term covers axial hops by Parseval on the symbol
derivative and Cauchy's inequality over $2M+1$ coefficients.

Write $N_A=A^{3/2}$ and $D_*=AK,AH_g$ in the sectors of $\Psi,\Phi$, respectively. The form $[D_*,H_L]$ is bounded by 22 times the product of the two $H_L^{1/2}$ norms. For gauge terms take adjacent weight differences, with logarithmic slope at most $5/A$, and sum four incidences. Matter costs less than $10^{194}A^{5/2}g^2/\ell<1$. Inserting $\sqrt{H_L}\,v$ in the sector lower bound for $\|v\|\le1$ gives $9.135\|H_L v\|\le\|D_*v\|+609/8+22$. Indeed splitting the square-root resolvent integral for the commutator at $t=\|H_Lv\|$ costs at most
$22(t/2+2t)/\pi<22t$. Thus $\|H_L\Psi\|<11$ and $\|H_L\Phi\|<103$ since $\|AH_g\Phi\|\le837$.

A variational comparison limits excited matter occupations. Exchange a translated cube with an antiperiodic vacuum, then test the same input afresh with smooth momentum cutoffs that preserve the lowest Weyl modes. On cut faces sum charges over squares of side $2.5\times10^{51}$ using independent vacuum copies for separated points. One-point functions for $\mathrm{SU}(4)$ stabilizer generators vanish in the smooth comparison. Sampling costs $<10^{-120}$ in normalized expectation by Sec.~\ref{sec:matter-d}.

Two local estimates enter. On side $10^{60}$ a symmetry rotation changes the vacuum up to phase by $<3\cdot10^{-207}$ by Eq.~\eqref{eq:ang-align}. Subtracting the ground vector on both sides of the shifted Hamiltonian makes the excess quadratic. The join acts only on decoupled modes, so the excess splits into nonnegative costs on the two copies. Transfer local differences to side $B$ by Eq.~\eqref{eq:mat-prep-local}. With energy norm per site below $10^{100}$, restoring the densities by Eqs.~\eqref{eq:mat-attenuation} and~\eqref{eq:mat-delete} costs $<2\cdot10^{-310}$ per site.

On a ball of constant registers of radius $Y_0=1.21\cdot10^9$ ($2\cdot10^9$ in the last comparison), the transformed site charge is bounded by $10^{23}$ per generator. Restrict the preparation to radius $\Delta_H$ by Eq.~\eqref{eq:mat-delete} and lift to the test torus of side $m=5\times10^{26}$. Sampling costs $<10^{-380}$ there. At fixed activation flags the one-site estimate following Eq.~\eqref{eq:prop-halo} permits adjoining exterior constants. We retain centers through $5Y_0$ by integrating the commutator with omitted rows, whose shortened supports of radius $13\cdot10^6$ miss the propagated probe. Since $11Y_0+1<r_*$ the masks stay fixed and the restricted estimate following Eq.~\eqref{eq:ang-charge} applies.

For a comparison cube of side $B$ we obtain the following bounds on $(\sum_i\|J_i\chi\|^2)^{1/2}/N_A$, summing links and generators within the indicated radius of $u$.
\[
\begin{array}{crrrr}
 \chi&\text{radius}& B&\text{iterations}&\text{bound}\\
 \Psi,\Phi&2A&10^{133}&40&3\times10^{27}\\
 \Psi&2\cdot10^{144}&10^{128}&40&2859\\
 \Phi&2\cdot10^{146}&10^{130}&20&5\times10^{21}
\end{array}
\]
\paragraph{The three charge comparisons.}
The first comparison controls the current throughout the wave packet. The other two resolve smaller neighborhoods of the endpoint $u$, where many transport paths meet. In the following box comparisons we use the local notation
\[
\begin{array}{ll}
 2P,\ B & \text{test radius and comparison side}\\
 Y_0,\ k & \text{constant-register radius and pass count}\\
 \rho,\ Z & \text{failure and occupation bounds per cell}\\
 E_{\rm q} & \text{free excitation energy bound per cell}\\
 C_0,\ C & \text{site charge on pins and general states}\\
 F,\ D & \text{filters in the exchange and energy saving}\\
 F_0,\ F_1 & \text{previous and new field reduction factors}\\
 S_b & \text{strip cost per cell}
\end{array}
\]
The operator $K$ remains the shifted Hamiltonian with the external adjoint. Write $e_j=10^j$, $V(t)=(2t+1)^3$,
$C_0=e_{23}$, $q_b=e_{124}$, $r=e_{27}$, $d=2e_{13}$ and $D'=e_{14}$. In row order take
$A'=(A,A,6090e_{167})$, $\lambda'=609/A'$,
$\epsilon=\delta-1.504\lambda' q_b$, $I=e_4/(A' B^3)$,
$\tau=144000B^3g^2$, $s=e_3Bg(A/P)^{3/2}$.
The larger $\lambda'$ in the last row only weakens the estimate.
A failed register costs at least $\epsilon$ after allowing
$1.5\lambda' q_b$ for charge transfer and
$48\tau e_{252}V(Y_0)<.004\lambda q_b$ for the kinetic square.

The first row also applies on the enlarged side to any unit
$\Omega$ in the same joint sector with $A\langle K\rangle\le800$,
$A\|K\Omega\|\le e_{17}$ and $\|H_L\Omega\|\le103$.
The first bound fits in $I$, the last controls path errors and
the second enters the time average below.

Transport the matter in each box to a common root along the paths below. Compare with the smooth, unjoined Hamiltonian on the antiperiodic box of side $B$. In each orientation of the symmetry average undo the ordinary preparation $\widehat V$. Let $\rho$ bound the mean number of failed registers per cell. We cannot bound the full quasiparticle number by the energy uniformly in $B$, since the light spectrum extends to zero. Instead, with $P_+$ the positive Nambu projector and $\Gamma$ the quasiparticle density matrix, let $Z$ bound the mean per cell of
\[
 \operatorname{tr}(\xi_j P_+\Gamma P_+\xi_j).
\]
The switches $\xi_j$ below remove the lowest light momenta. We start at $j=0$, counting throughout the box, and subsequently restrict the sum over columns to the interior. The first replacement pays, in order, for cut hops, charge, kinetic energy, frame changes, local errors and input excess, giving
\begin{align*}
 H_0={}&13717/B+2469729\lambda'+72\tau e_{132}\\
 &+s(28800e_{127}+3456q_b)+e_{-270}+I .
\end{align*}
To see the surface cost, direct the hops across one seam along a line from left to right. The Fock space norm of this crossing term including its adjoint equals the trace norm of the directed block, since its singular values occur with both signs in the one-particle spectrum. For a scalar symbol $\varphi$ the row at depth $j$ has trace norm at most $30(\sum_{l\ge j}|\widehat\varphi(l)|^2)^{1/2}$, counting spin and flavor. Sum the rows by Cauchy--Schwarz with weights $2j-1$, whose partial sums are $l^2$. For the kinetic and two mixing blocks together, Parseval and $(F_{\rm kin}')^2+3(d_1')^2\le1$ give at most
\[
 30\sqrt{(1+\tfrac12\ln(2M))(1+4/3)/2}<254 .
\]
Here the factor $1/2$ counts positive displacements. The two box faces and the antiperiodic seam, three axes, three generations and two energy evaluations give $54\cdot254$ per unit area. The angular terms at the cut add at most $200r_H e_{-35}<1$. We give the charge estimate below.

Use $\rho=H_0/\epsilon$, $Z=512H_0/\delta$ by the excitation
energies. Allow free excitation energy per cell $E_{\rm q}=1.001\delta H_0/\epsilon$
in the first row, $2e_9/B$ in the others.

To improve the estimate we change only the interior, starting each time with the original state. Exchange the registers at clearance at least $10r$ from the faces with fresh constants. With $I_b$ the projector on this interior and $F=P_+\chi_j$, mix the quasiparticles with empty auxiliary modes by exponentiating
\[
 \frac{\pi}{2}\begin{pmatrix}0&-F I_b\\ I_b F&0\end{pmatrix}.
\]
Discard the auxiliary modes and restore the preparation and the original frame. Before restoring the preparation the density is $T\Gamma T$, with $T=\cos[(\pi/2)\sqrt{F I_b F}]$. At pass $j=0,\ldots,k-1$ we count with $P_+\xi_{j+1}$ at clearance $14r$.
On $\mathrm L$ and its holes take the switch $S$ of Sec.~\ref{sec:matter-b}
at argument $(|\mathbf p|^2-a^2)/(b^2-a^2)$ for radii $[a,b]$.
Use $\xi_0,\chi_0,\ldots,\xi_k,\chi_k$ on
$[.1,.2],[.3,.4]$, then $10^{-4}[4005+bi,4005+bi+c]$
for $0\le i<2k-2$, then $[1.091,1.136],[1.140,1.185]$,
with $(b,c)=(88,85),(181,175)$ for $k=40,20$. Use one on the
other modes. In the smooth comparison these filters commute
with the one-particle Hamiltonian and preserve the vacuum under the exchange. With $I_b=1$ the saving weights each occupation by $\sin^2(\pi\chi_j/2)$, one on the support of $\xi_{j+1}$. To see the effect of the cut put $D=P_+\sin(\pi\chi_j/2)$, $C_T=T-1$, $Z_j=P_+\xi_j$, and write $h$ for the smooth one-particle matrix. Add back to the change in energy the nonnegative saving $\operatorname{tr}(\Gamma Z_j I_b D h D I_b Z_j)$. Since $Z_j F=F$, the result is
\[
 \operatorname{tr}\!\left[Z_j\Gamma Z_j
 (C_T h+h C_T+C_T h C_T+I_b D h D I_b)\right].
\]
The bracket vanishes for either constant value of $I_b$. Thus up to the localization tails we pay only on the strip at clearances $6r$ to $14r$, where we use the preceding count.

For the filter tails take Taylor coefficients in one momentum component through order 3000, weighted by $(5e_{-11})^j$ at order $j$. The squared-radius arguments vary by at most $200(t+t^2)$ at displacement $t$. For $E$ of Sec.~\ref{sec:matter-b} Cauchy's bound on the disk of radius approaching the positive argument gives coefficients $\le(2j/\mathrm e)^j$. Geometric expansion with denominator $>.25$ bounds the nonconstant sum of each switch by $.00021$. For the Hamiltonian switches 40 replaces 200, giving $.000041$. The unscaled matrix then varies by less than $.00082$. On the retained space the gap $1/512$ suffices to expand the spectral projection by the imaginary-axis resolvent. With weighted sums below $e_3$ on the filtered columns, integrating by parts and summing shells beyond $w=5e_{14}$ gives
\[
 2e_5\,3000!\,(5e_{-11})^{-3000}w^{-2997}<e_{-2700}.
\]

The occupation tests can cover many sites. At fixed flags, one ordinary preparation enlarges their dynamical support by at most $e_{13}$ up to relative error $e_{-1600}$ for initial radii $b\le2e_{19}$. Keep the flags themselves. Trim generator rows at $13e_6$ by Eq.~\eqref{eq:mat-terminal}. Compare with evolution retaining only centers through $b+e_{12}$. In Duhamel's formula a discarded row can meet this evolution only in the boundary shell. Pull the row back and average over unitaries at each input site. The ordinary part of Eq.~\eqref{eq:ang-radius} bounds each commutator with a site unitary by $4e_{-1600}$ times the row norm. Indeed one can lift this patch to side $e_{60}$, with the unused centers suppressed in the absolute propagation bounds. Summing over $<e_{60}$ sites and boundary rows of total integrated norm $<e_{80}$ costs $<e_{-1400}$ for a unit input. The commutator is itself supported within $b+2e_{12}$. Repeat on this input for the remaining interval. The twice iterated remainder is below $e_{-2800}$ before restoring the row tails.

Average over the lower corner and a uniform root $a$ in each box.
Use at most $(4P+(2k+12)B+50)^3<65P^3$ placements, shrinking
the set by $B$ at each face per pass. Every target has at least
$.99B^3$ interior occurrences. Reach $z$ in $B$ rounds by updating
each axis to $a_i+\operatorname{sgn}(z_i-a_i)\lfloor j|z_i-a_i|/B\rfloor$
at round $j$. Neighboring paths sweep at most two faces per round.
At distance $l$ from $a$ each edge is used at most
$\sum_{j\ge l}(3B/j)^3\le50B^3/l^2$ times.
A path has at most ten steps per shell, so Cauchy's inequality
costs at most $1000B^3$ in the kinetic square before the generator
multiplicities in $\tau$.

A fixed offset has rms field at most $s/B$ by the bound on $H_L$.
When the field is tested on an event of mean at most $x^2$,
the reverse step $l\ge1$ has offset probabilities of mass at most one and maximum $8/l^3$ by rounding. For either family of field squares on the plateau, the norm of their sum acting on the input is at most $2100\ell^2$. Indeed in $L_u^2$ use
\[
 p^2v+vp^2=2pvp+[p,[p,v]]
\]
on momentum components and magnetic energies $v$. The double derivatives cost at most $101e_{24}A^3g^4<\ell^4$ by incidence and the sum of weights. Thus each weighted part costs at most $104\ell^2$ by the norm bound on $H_L$, and its coefficient on the plateau is at least $.0499$. With an independent root for the event, Cauchy over offsets gives a tested mean square in units $(s/B)^2$ bounded by $\min(1,25P^{3/2}x/l^{3/2})$. Here the offset law has $\ell^2$ norm at most $\sqrt8/l^{3/2}$ and the translated tests use at most eight copies of the placement set. For a momentum integrate by parts
once on the positive local approximation of the event. Its
derivative costs $4V(2r)e_{126}<e_{220}$ before $g^2$, giving
an additive rms allowance $e_{-100}$.
Summing rms bounds over steps gives the factor
$\Lambda(x)=\min(1,(1+20\sqrt{P^{3/2}\sqrt B\,x})/B)$.

In the second row only, use
$\Lambda(x)=\min(1,(1+20P\max(x,e_{-85})^{2/3})/B)$.
For this improvement put $S=A[K,H_L]$.
The second commutator $[H_L,S]$ costs $<e_{-480}$ in the
$H_L$ form metric. Indeed with $\alpha=g^2/\ell$, $\beta=g^2/\ell^2$
the incident gauge terms and the two or three matter derivatives
cost at most
\[
 2e_{27}\beta+2e_{18}A(\alpha^2e_{587}
 +\alpha^3e_{882}N_A+\alpha\beta e_{138}N_A).
\]
Test $AK$ on a smooth function of $H_L$ rising from zero to
one on $[8.4,8.5]$. Commuting twice by Fourier inversion costs
at most $22e_{10}e_{-480}$ using first absolute Fourier moment
$\le e_5$ for the even low cutoff. Since
$9.135-609/(8\cdot8.4)>.07$, the discarded
$H_L^{1/2}$ norm is $<e_{-233}$. On $H_L\le8.5$ commute
the square root of $10-H_L$ through the compressed positive
test. This costs at most the commutator with $H_L$ divided by
$2\sqrt{1.5}$ by the Sylvester equation. The latter is bounded
by $6e_4 N_A\alpha e_{220}$. Restoring the tails leaves
$11\max(x,e_{-85})^2$ for the tested field square in the $H_L$
metric. The offset maximum now gives
$\min(1,144(P/l)^3\max(x,e_{-85})^2)$ before summing roots.

Each pass uses the preceding occupation estimates to reduce the cost of changing frame. Let $F_0$ be the preceding field reduction factor, initially one. For each site in the new strip choose a uniform relative position in the preceding interior and a fresh independent root. At fixed relative positions the shift of the box corner is injective. By Haar invariance we can match the frames at the site while keeping the activation flags. Telescope the relative rotations outwards. In each frame difference the squared length of the matter charge at a site, divided by $e_{252}$, is a positive contraction independent of the roots. This normalized Casimir commutes with the rotations along both paths, so its preceding bound gives the factor $F_0$. At a fixed offset, still averaging over placements, the bounds $m,n_o$ on register failures and occupied columns respectively become
\begin{align*}
 E(a)&=100aV(a)e_{126}s F_0,\\
 m&=3\rho+12E(d)^2+e_{-1000},\\
 n_o&=3Z+4e_7 E(6D')^2+e_{-1000}.
\end{align*}
The ratio of placement multiplicities is at most $65/(64\cdot.99)$. Squaring the sum of the old amplitude and the frame error costs another factor two, giving the coefficient three above. A union bound and the norm of the rotation
into empty modes give bounds $t,v$ on the failure and local
replacement amplitudes,
\begin{align*}
 t&=\sqrt{V(Y_0)m},\quad p=200V(2r)(m+n_o)+e_{-220},\\
 v&=10\sqrt{V(2e_{15})m+V(3e_{15})n_o+e_{-800}}.
\end{align*}
We can now bound the rms site charge by $5C$ with $C=C_0+(12q_b,12q_b,e_{126})t$. For the failure test weighted by a field use $F_1=\Lambda(5C/e_{126})$, averaging the fresh test root before the path used in the exchange. This comparison works even for a state without translation invariance. With $d'=5e_9$ take
\[
 b_1=e_{126}s F_1
 \begin{cases}
 100dV(d),&\text{first row},\\
 100d'V(d'),&\text{second row},\\
 4800dV(5d),&\text{third row},
 \end{cases}
\]
adding $e_{-190}$ in row two for restricting the product of
one-site tests to $2Y_0<d'$. In the linear frame error first
separate the light charge and sites within $16r$ of a cut.
A failed bra costs the full site length times the field
reduction. For two passing ends restore the local vacuum on
both sides. Its scalar vanishes by averaging the rotated
traceless generator before taking absolute values. The remaining
terms cost the two replacement amplitudes and the inactive
probability. Two failed ends require the weighted failure test.
Thus use the smaller of $C$ and
\begin{align*}
 &(4000,e_8,e_8)+1000rC/B+5C[\Lambda(t)+e_{-100}]\\
 &+100C_0[v+\Lambda(v)+\sqrt{V(2r)m}+e_{-100}]\\
 &+e_{126}[t\Lambda(t)+b_1]
\end{align*}
as $C'$. Keep $C$ for the kinetic square. The ordered second
derivative costs $T_2=e_{296}$, reduced in row two to
$\min(e_{296},e_{302}(F_1+e_{-95}))$ by bounding its outer
generator on the input. The frame error is
\begin{align*}
 M_0={}&e_4s C'+\tau(72C_0^2+3300rC^2/B)\\
 &+s^2T_2+e_{-399}.
\end{align*}

In the transported frame the box matter transforms only at the root. The marginal on the remaining variables is unchanged. By subadditivity and duality the increase of $d$ is bounded by the sum of the incoming and outgoing box lengths.

To bound either length by charges in the $\mathrm{SU}(4)$ stabilizer, let $P_w$ project orthogonally to the line fixed by this stabilizer and let $L$ be any two-plane. In each orientation use the generator $2P_{P_w L}-P_w$, where $P_{P_w L}$ projects onto the image of $L$. Its orientation average is $\tfrac43(P_L-2I/5)$ by invariance and the mean trace $8/5$ on $L$. Take the first two weight directions and the negative test on the last two. On a highest weight,
\[
 d(\nu)\le\tfrac43\max(\nu_1+\nu_2,-\nu_4-\nu_5).
\]
Thus a common invariant upper bound for the two averaged tests bounds $d$ on each multiplet. For the first replacement the stabilizer generator has defining eigenvalues $1,1,0,-1,-1$. The positive weights in the $\mathbf{10}$ and $\overline{\mathbf5}$ sum to four and two respectively. Filling all positive weights thus bounds the fermion charge of either sign by $6\cdot4\cdot3(1+19^3)=493920$ per cell, counting both spins and species on each grid. After charging the failed registers separately, $1.5(493920+1)<1234811$ allows for sampling. The incoming and outgoing bounds and the center allowance therefore fit $2\cdot1234811+107=2469729$ in units of $\lambda'$.

To separate the surface term, sum the charge at clearance $\ge20D'$ from the faces. At fixed activation flags, commuting this sum through the preparation leaves only crossing rows up to the sampling and localization errors. Indeed on interior rows it is the total stabilizer generator. Lift each row separately, keeping its mask fixed. The integrated sampling error per row is below $e_{-380}$ by Sec.~\ref{sec:matter-d} on the test torus of side $5e_{26}$, before using $2e_{126}V(5r)$ for the commutator. Keeping all flags, restrict the difference to the collar of width $3D'$ by taking the exterior expectation in constant active registers and normalized traces otherwise. Its scalar part averages to zero by the residual $\mathrm{SU}(4)$ rotations. Within the collar a failure costs the full charge, while on constant registers we use $C_0$. This gives the surface term $R_s$ alongside light and register contributions. In the two local comparisons take
\begin{align*}
 R_s&=2200(4C_0+e_{126}p)D'/B,\\
 R_l&=2E_{\rm q}e_{37}+2e_{-102}+2n_o+180e_7r/B+e_{-199},\\
 R_b&=3[R_s+R_l+e_{-129}+q_b(e_{-229}+90rp/B)] .
\end{align*}
Here $e_{-37}$ splits the light cone into the momentum volume
and the part controlled by $E_{\rm q}$. In the first row factor out the $\mathrm L$ modes with $|\mathbf p|\le.3$ in the interior exchanges. They are spectators even with the spatial cut, since $F$ acts first on the system and annihilates these modes. On the exterior surface project each non-$\mathrm L$ site generator onto Casimir length at most $e_{39}$. Sum the signed generators over a tile before taking the absolute charge. For Casimir length $S_i$ the discarded tail is bounded by $S_i^2/e_{39}$. Since $S_i$ on the pin column has norm at most $10C_0$, separating pin and failure amplitudes gives $200C_0^2/e_{39}$ on the pin. The failed part costs at most $e_{128}p$. The mean-square estimate for the clipped sum on each tile
uses nearby pairs through $5e_{18}$ and the frame variation
$e_5V(3D')e_{126}(2.5e_{51})s$. Including the nearby fraction
$(e_{20}+1)^2/(2.5e_{51})^2$ and $e_{-110}$ in local errors
costs $<e_{-61}$. Failed and occupied sites add
$e_{48}\sqrt{m+n_o}$. Hence also allow
\begin{align*}
 R_s&\le(400D'/B)[202e_7+e_{128}p\\
 &\hspace{42pt}+10e_{39}\sqrt{e_{-61}+e_{48}\sqrt{m+n_o}}],\\
 R_l&=7E_{\rm q}+2n_o+(e_{25}+e_{12}pr)/B+e_{-258}.
\end{align*}
Use the smaller surface bound and replace $e_{-229}$ by
$e_{-263}$ in $R_b$.

We need a cost linear in $m,n_o$ on the strip. For this purpose compare the smooth Hamiltonian in the exchange orientation with an independently sampled orientation. In their difference the light hopping and mixing cancel. For either orientation undo its preparation, let $h_0$ denote the unscaled one-particle matrix and put $F_*=P_+\chi_k$. The difference is $\delta$ times the difference of the following operators, each returned to its own frame,
\[
 N_{\rm fail}
 +\sum_e {\rm Re}\,[a^\dagger(F_*e)\,a(h_0 F_*e)] .
\]
Here $N_{\rm fail}$ counts failed registers, $e$ runs through an orthonormal Nambu basis localized by cell and $a$ annihilates quasiparticles. Indeed the omitted part of the energy is entirely on the decoupled light cone and is invariant. The input difference averages to zero. Near a face the exchange leaves the input unchanged, and deep inside we can use the vacuum estimate.

On the strip restore the registers within $r$ of a tested cell and repeat the rotation into fresh empty modes within $2l$, $l=5e_{18}$. This restores the vacuum on the tested columns up to localization tails since $\chi_j=1$ on the support of $\chi_k$. The mean squared change of state is bounded by
\[
 36 V(r)m+8V(3l)n_o+e_{-1000}
\]
by the union bound and the norm of the rotation generator on the empty auxiliary state. Bound each product by half the sum of the two squared annihilation norms before using this estimate. The coefficient of the squared change is at most $6\delta(1000e_7+3)$ per cell for the two orientations. With strip fraction at most $90r/B$ and free boundary cost $20000l n_o/B$, the total strip cost $S_b$ is bounded by $(e_{81}m+e_{59}n_o)/B$ plus $e_{-303}$ in the first row or $2e_{-270}$ in the others.

The initial estimate bounds the free excess plus $\epsilon$ times the failure density by $H_0$. Even retaining the full register cost, the output excess is bounded by $S_b+\delta H_0/\epsilon$, below $E_{\rm q}$ at every pass ($S_b+7H_0<E_{\rm q}$ locally). Minimality now gives the next bounds on the original input,
\begin{align*}
 W&=M_0+S_b+\lambda'(R_b+107/B^3)+I,\\
 (\rho,Z,F_0)&\gets(W/\epsilon,512W/\delta+e_{-1200},F_1).
\end{align*}
Round the first two entries up in units $e_{-265}$. With
$C_{\rm pin}=C_0+12q_b\sqrt{V(Y_0)\rho}$ the site charge and current
norms in units $N_A$ are at most
\begin{align*}
 &5\sqrt{65/.99}\,C_{\rm pin}(P/A')^{3/2},\\
 &70[20C_{\rm pin}+e_5+3+4800s(e_{290}+e_{100})](P/A')^{3/2},
\end{align*}
respectively. The last term restores the actual frame
by the second derivative and $70^2>72\cdot65/.99$ counts the
directions and placements. Use 100 in place of 70 in the first row. We obtain current bounds $2.103e_{27},2292,2.864e_{21}$, within the allowances in the table. The second row also gives a site charge bound of 57 on $\Psi$.

\paragraph{The first-order matrix element.}
The first-order term needs a stronger estimate than the norm of the current. It uses the same $\Phi$ for all colors and positions. Take the ket $\Omega=\Psi$ or any normalized input satisfying the first-row sector and energy conditions above, including the signed perturbations verified below. For fixed spatial direction $i$ let $J_{xi}$ be the adjoint current on the link from $x$ in direction $i$, with transport $F_{xi}$ to $u$. For fixed scalar weights $|w_x|\le1$ independent of fields, color and the symmetry average, we will show
\begin{align*}
 &\frac{.99}{65A^3}
 \left|\sum_{|x-u|_\infty\le2A}w_x
 \sum_{a=1}^{24}\langle\Phi,(F_{xi}J_{xi})_a\Omega_a\rangle\right|\\
 &\hspace{60pt}\le24\cdot4.515064\times10^{-93}.
\end{align*}
To recover the spatial sum from the box comparisons, let $n_x$
count the interior occurrences of $x$ in the last pass.
Use weight $.99B^3w_x/n_x$ on each occurrence and zero elsewhere,
with the same uniform root average. These weights have modulus
at most one. Summing over box positions and offsets and dividing
by $65A^3 B^3$ gives the stated normalization.

Contract the external adjoint before taking the absolute value.
We estimate the left side divided by 24, restoring that factor
once when summing the three directions. For axial hops average
the light bilinear under free evolution through time $10^{42}$
before separating colors. Commuting its time derivative back
to the two states costs $K\Omega$, $H_g\Phi$ and the kinetic
commutator. Orthogonal momentum shells suppress pair creation.
Below $2\times10^{-33}$ use momentum volume.
Use the first row's final
$\rho<8e_{-231}$, $Z<3e_{-228}$ and $E_{\rm q}<22e_{-130}$.
Set $h=h_a$, $T_h=V(h)$, $H_c=3h\delta$,
$p=V(Y_0)\rho$, $p'=V(6Y_0)\rho$. On the differentiated density
a failed register costs $\sqrt\rho$, an occupied annihilator
$\sqrt Z$. Commuting a creation operator to the bra adds a
rank term by anticommutation. Thus use
\[
 R_m(t)=3T_h\sqrt\rho+m(4T_h\sqrt Z+2\sqrt{T_h t}).
\]
For one and three generations take $m=1500,2600$ by
$16\sqrt{60i}+2.936\sqrt{128\cdot19^3i}<2m$ for $i=1,3$.
Split each state according to failure within $Y_0$, failure only in the larger ball of radius $6Y_0$, or no failure there. If both fail within $Y_0$, resolve the commutator generation by generation. On one register the squared generator length is at most $24q_b+4q_b(q_b-1)$, since $\sum_a T_a\otimes T_a=5\,{\rm Swap}-1$ on two defining factors and the mixed pair has upper bound one. Including fermions and both orders costs $4.001q_b$ when that generation fails on both sides. Sum by Cauchy over generations. With one passing side the generator costs at most $\sqrt{24}C_0$ in joint norm. This leaves nine terms from resolving the generations and three other pairs with both sides failing within $6Y_0$. Combine the two failure projections when the other side passes through $6Y_0$. Thus with at least one failure the bound is
\begin{align*}
 \tfrac5{24}(.193)H_c\big[&
 4.001 q_b\sqrt p\,R_{1500}(p)\\
 &+120C_0\sqrt{p'}R_{2600}(p')\\
 &+10C_0(R_{2600}(p')+\sqrt{p'}R_{2600}(1))\big].
\end{align*}
Here $\sqrt{h(h+1)/3}<.193\cdot3h$ and Cauchy repeats
only one bra, costing $\sqrt{24}<5$ in place of 24.
Put $a=2e_{-33}$ and
$z=2\sqrt{V(2e_{15})\rho}+(11/7)\sqrt{V(3e_{15})Z+e_{-1100}}$.
The two passing ends, change of frame and axial hops add at most
\begin{align*}
 &48e_4C_0 H_c z+2000C_0 V(2r)\rho\\
 &+4800s(e_{290}C_{\rm pin}/(12q_b)+e_{100})\\
 &+77760[2\sqrt Z+24\sqrt{E_{\rm q}}/e_{42}
   +(E_{\rm q}/a+6a^3)/60]+e_{-99}.
\end{align*}
The last bracket separates occupied modes, pairs and the low-momentum contribution. For pairs, divide the larger energy into dyadic shells $(t/2,t]$. Averaging gives a denominator $E+E'$ for positive energies $E,E'$. Write its reciprocal as $\int_0^\infty e^{-sE}e^{-sE'}\,ds$ to estimate the two endpoints separately. The mode volume gives $O(t^{3/2})$ in norm on one end and the occupied end costs $\sqrt{2E_{\rm q,t}/t}$ for shell energy density $E_{\rm q,t}$. The remaining $1/t$ cancels and $\sum_t E_{\rm q,t}\le E_{\rm q}$ after summing positions. In returning from the average, truncate
each light wave at $e_{74}$, with tail below $e_{-1200}$ by
64 integrations by parts at derivative scale $e_{44}$.
For the contracted bilinear $O$ use
$[H_{\rm m},O]=H_g O-O K-[T_g,O]$. Here $T_g$ includes
the local change in the link kinetic energy. The potentials
commute with $O$, and the penalties agree since $O$
intertwines the two representations. The first two terms
cost $2e_{23}/A$. Subtract kinetic forms before estimating,
leaving one derivative on the transporters. Differentiating the
external frame costs at most $2e_{15}N_A e_{-422}$.
The other paths and changing frames cost $2e_{-162}$, using
$\sqrt{V(e_{74})}<4e_{111}$ on the differentiated kernel and
$s=e_{-288}$ at the largest coupling. Their sum is below $e_{-147}$,
hence below $e_{-102}$ after multiplying by $6\cdot81e_{42}$.
Using the final iterates before coarse rounding of $\rho,Z,E_{\rm q}$,
the sum of these estimates is below $3.231e_{-93}$ in the
normalization with the factor 24 removed.

We must still bound the largest coefficient multiplying a
single current. Apply Cauchy's inequality in momentum space to
the unit rows $f_j^0,d^*f_j^0/\sigma_0$ before restoring
the factor $\sigma_0/\sigma_j$.
In one coordinate the first three moments of the scalar
Laplacian are at most $4/b^2,44/b^4,1024/b^6$, by integrating
the squared derivatives of $(1-t^2)_+^3$ and Jensen on each
difference. Thus the full Laplacian norm is at most $700/A^2$
on either unit row, using
$(3\cdot1024+18\cdot44\cdot4+6\cdot4^3)/(2\cdot1.95^2)$
for the squared companion norm in units $b^{-4}$.
Use weight $1+(A^2\omega^2/404)^2$. Below $|\mathbf p|=.1$,
$\omega\ge.999|\mathbf p|$ and a momentum cell has radius
$<.0042/A$. Thus the mean inverse weight is below
$1.01\cdot404^{3/2}/(4\sqrt2\pi A^3)$ by radial integration,
including $O(A^{-4})$ above the cut. Free propagation preserves
this weighted norm up to the spatial tail estimated below.
This gives the maximum $44/N_A$, and $1/(.64\sqrt{10})<.5$. For $65A^3/.99$ placements the coefficient including all 24 colors is $2\cdot .5\cdot24\cdot3\cdot65\cdot44 A^3g/(.99\cdot837)<249 A^3g$, where $.5$ covers the companion test normalization. Thus $249 A^3g\cdot4.515064\times10^{-93}<.051$.

At second order the derivative of the common leg, from the intermediate point to $u$, inserts a second field. If the current acts on this field, its longitudinal part probes the charge at $u$. The signed incidence has a point source and an opposite uniform source. For the point source we split the inverse Laplacian at heat time $D_h^2$, $D_h=2\times10^{131}$. Radial integration bounds the squared norm of the short potential by $\pi D_h/12$. Gauge covariance converts the current contracted with its gradient to a commutator with the smeared site charge. This lets us use the stronger charge bound $73N_A$ in $\ell^2$ within $10^{144}$ on the original stationary vector.

For the other terms we need the current estimate with a field already acting on $\Psi$. Add and subtract a multiple of this inserted vector, choosing the relative phase to make its overlap with $\Psi$ imaginary. Both norms are at least one. We bound the excess energies of these two trials before recovering the desired matrix element by subtraction.

\paragraph{Ordered products.}
Repeated use of the field equation puts many fields on the
same state. To control their joint norm, divide each by $\ell$
and take moments of the local gauge energy. We need
\[
 \|H_L^{4281/2}\Psi\|\le
 \left(\frac{609/8+22.1\cdot2140}{9.135}\right)^{4281/2}
 <10^{8000}.
\]
Here are details of the iteration. Write $H_L=\sum_i X_i^2$
using the weighted electric fields, real and imaginary
plaquette chords and the identity. Let $M_j(v)$ be the root
sum of squared norms of all ordered products $X_Iv$ of
length $j$. With $S=A[K,H_L]$, for $R=H_L,S$ we use
\[
 \left(\sum_{|I|=j}\|[X_I,R]v\|^2\right)^{1/2}
 \le 10^{-25}M_j(v),\qquad j\le4280.
\]
Expand at one position and move preceding fields past
multipliers only. Write $\alpha=g^2/\ell$, $\beta=g^2/\ell^2$.
Only incident gauge terms contribute, costing $\beta$ for a mixed
pair or $\alpha$ times one field for two momenta. A free
weighted index costs $10^4N_A$. The first matter derivative
costs $10^{134}$. Further derivatives insert generators without
changing the frequency support along any one link. This support
is bounded by twice the number of sites in a term times the
site charge, below $10^{290}$. Thus each derivative costs
at most $10^{291}$ by the Bernstein inequality. With
$N_A\alpha=g/100$, $N_A\beta<10^{-260}$, the gauge and
matter terms with $b$ further hits together cost at most
\[
 10^{50+13b}\big[N_A\beta\alpha^b+
 A10^{134}N_A\alpha(10^{291}N_A\alpha)^b\big]M_j(v).
\]
Here we allow $4300$ positions, eight multiplier choices,
$10^5$ for incidence or a free index after extracting $N_A$,
and 23 for local matrix derivatives per hit.

Comparing $M_2(v)^2$ with $\|H_Lv\|^2$ leaves
$\sum_i\langle X_iv,[H_L,X_i]v\rangle$. On the ordered
arrays this gives
$|M_{j+2}(v)-M_j(H_Lv)|\le2\cdot10^{-25}M_{j+2}(v)$.
Also $[H_L,S]$ costs $2\cdot10^{-25}$ in the $H_L$ form
metric. Commuting $H_L^{-1/2}$ through $S$ by its resolvent
integral gives $\|SH_L^{-1}\|<22.01$. Commuting through
the arrays now costs
$\|H_L^{j/2}Sv\|\le22.1\|H_L^{(j+2)/2}v\|$ for $j\le4279$.
Apply the lower bound on $AK$ to $H_L^p\Psi$ with $p=2140$.
In each of the $p$ commutator terms move half a power to
the bra when available. Spectral interpolation gives the
stated moment.

Within $2.1A$ each squared rescaled field has weight $>.499$.
A profile initially supported within $.641A$ stays within
$1.95A$ up to exponentially small tails for $|t|\le1.30A$.
Conjugating free evolution by $\exp(\pm z_i/10)$ in coordinate
$z_i$ gives growth rate $\sinh(.1)$, and
$(1.95-.641)/10-1.30\sinh(.1)>.0006$.
This controls omitted terms at the radius-$2A$ boundary.
For iterated products follow any one index through its
successive parents, treating the others as spectators.
The intermediate point lies inside $.64A$ and the rounded
paths stay within the coordinate extrema up to bounded
shifts. Allow $.0002A$ per step for these shifts and the
exponential tail, and speed $1.01$ during free propagation.
Even $.641+168\cdot.0002+1.01\cdot1.30<1.995$.

A second bound uses the energy needed to excite a high-frequency mode.
On the covering lattice multiply each frame by a taper $\chi$ decreasing linearly from one to zero between radii $1.995A$ and $1.999A$, keeping the frames to the left of the fields. For one factor the source becomes $\chi(\dot O-DO)-[D,\chi]O$, with each incident difference of $\chi$ bounded by $300/A$.
The free generator $-iD$ has eigenvalues $0,\pm\omega$ with $\omega^2=4\sum_j\sin^2(k_j/2)$.
For $a$ factors project each tapered field index onto the negative transverse branch before contracting with the external color. Acting on $\Psi$, the resulting column $V_-$ satisfies
\[
 (K+\textstyle\sum_j\omega_j)V_-=
 (\mathcal P_{\rm ext}-\pi_*)V_-+\mathcal R ,
\]
where $\mathcal R$ is the projected source multiplied by $-i$. Indeed, the time derivative uses $H_{\rm dyn}$ whereas $K$ includes the charge penalty.
On an output sector of penalty $\pi'$ the denominator is
$K+\sum_j\omega_j+\pi_*-\pi'$.
Each transported field contributes one adjoint at $u$, so $|\pi'-\pi_*|\le1.5\lambda a$.
For all $\omega_j\ge10^{-119}$ we can absorb this shift, of relative size at most $1.5\lambda a\,10^{119}$.
Since $K\ge0$, multiplying the unshifted inverse by $\omega_j/4$ costs at most $1/4$.

For longitudinal fields use the divergence equation. Here we need a stronger bound on the electric divergence than we used for transport. Repeat the one-step comparison at each site of the $K$ minimum, including the local change in $c_e$ and the external adjoint in the joint charge. For a nonzero dominant weight $\nu$, decompose its positive and negative parts into steps of heights $a_r,b_s$ on the first $r$ and last $s$ entries. Then
\[
 \nu=\sum_{r,s}\frac{a_r b_s}{d(\nu)}
 (s\mathbf1_{\rm first\, r}-r\mathbf1_{\rm last\, s}).
\]
Divide the coefficients by 24 and round down to obtain a weight $\omega_c$ in place of the previous $\omega$. Both $\omega_c$ and $\nu-\omega_c$ are dominant with the original signs. Thus $d$ adds exactly and $\omega_c$ is center neutral. The penalty cannot increase. Rounding costs less than 80 in scaled Euclidean length. Even allowing $2\cdot10^{126}$ for matter and the external adjoint, the kinetic bracket is negative for $\sqrt5|\nu|\ge10^{130}$. Hence the covariant momentum divergence is bounded by $2\cdot10^{130}g^2$ per site. Summing in quadrature and dividing by $\ell$ costs less than $10^{140}g$ on the working cube.

To reverse a frequency in a squared norm, move the positive-frequency field to the conjugate product. Each exchange produces a commutator. A coefficient derivative costs at most $10^{25}N_A^2g^2/\ell$ and a mixed bracket $10^{12}N_Ag^2/\ell^2$ before lost frequency factors.

A vertex adding $i$ fields can act at any of $m$ factors. Each new field supplies $\ell$, and each time integral supplies $A$. For $t$ ordered integrals include $\mathbb E|s/A|^t/t!$ once, $s$ the signed time. Expanding the multiplier bounds this at $t=2j$ by $(1.30^2/1072)^j/(2^j j!)$. For odd moments use Cauchy before dividing by $t!$. Counting intermediate coordinates bounds the probability of a specified vertex at step $l$ of a rounded path by $500/l^3$. Split the new field at frequency $1/D$, $D=10^{119}$. Summing square roots of probabilities after step $D$ costs $46/\sqrt D$. Through $D$ use the low-frequency ball volume. At high frequencies integrate $\omega^{-2}$ through $1/l$, then bound the inverse by $l$.

For $a\le42$ selected fields weighted by $\omega/4$ and
$b$ others, $a+b\le168$, the ordered array has norm
$\le10^{-116a+4b}$ for negative and longitudinal projections.
Induct on $a$, first with $b=0$. Put a longitudinal field
first if present and use its divergence. For the magnetic
field the product of the six connected plaquettes of a cube
is the identity, so the linear sum leaves at least two
chords. Otherwise absorb the inverse with the frequency
weight on the field being differentiated. A two-field
source then costs $10^8\ell$ times the bound with one fewer
selection and two extra fields. For $b>0$ move the other
fields to the left and interpolate with the moment bound
for 4096 initial factors. Removing their weights and allowing
for frame derivatives gives at most
\[
 1.000001\cdot.499^{-b/2}
 10^{-116a+b(8600+116a)/4096}.
\]
For length $\le84$ contract against a tensor $T$ with
$\|\partial^j T\|_{\rm HS}\le10^{10j}$ in Hilbert--Schmidt
norm for specified derivatives through $j=168$, including
zero. Only after contraction do we allow either frequency
sign. Move each positive label once to the other word in
the squared norm, converting it to a negative label.
Relative errors per exchange, allowing $10^{120}$ per lost
selection, sum to $<10^{-7}$ over commutator types. There
are at most $168^2$ exchanges per branch, so the cost in
norm is at most two.

Relative to the unrestricted bound, low and high frequencies together give a factor $7/\sqrt D+3\cdot34\sqrt D\,10^{-120}<10^{-58}$ per selected insertion at distinct branching vertices. On the common leg only the inserted field qualifies. For the degree-$m$ remainder discard $i+1$ positions per vertex adding $i>1$ fields. With $d$ discarded positions and $s$ exceptional leaves, at least $\max(0,\lfloor(m-d)/2\rfloor-s)$ factors remain. At degrees six through eight retain the other fields in the projected current equation. Commuting $p\le6$ powers of $H_L$ with $AK$ costs at most $22.1p$ relative to that power, absorbed even at $\omega=2^{-544}$ since $A\omega>10^7$.

\paragraph{Currents in products of fields.}
We give the sums by degree since the low orders need more
than the uniform estimate on a long product. Use
$A_-=6090e_{167}<A$, $g=e_{-424}$ in upper bounds,
$u_0=A\ell$ and $J_*=3e_{27}$. Denote the upper bounds on the ordered
time moments by $z_t$, including $1/t!$, with $z_0=1$,
$z_1=1.30/32$ and $z_2=1.30^2/2144$.

At degree two one field remains when the current acts.
First consider the leg from the field to the intermediate
point. Its free coefficient is a matrix between the current
and the remaining field. Split the path at $S=Ae_{-45}$ steps
from the field. We use an operator norm near the field and
a bound on each row farther away, where the paths spread out.
In units $1/\sqrt A$, the operator bounds before and after
$S$ are $4e_{-37}$ and $e_9$, and each late row has norm
$\le64e_{35}/N_A$. Indeed the absolute row and column sums
per step before multiplying by the profile are $\le1,3900$
by counting the four possible starting corners. Schur's
bound over $3A$ steps is $190A$. Allow $600\cdot8\cdot4$
for choices, bracket and field order and $95/N_A$ for the
profile. For a single row telescope dyadic averages of
simultaneous translations of the two free indices.
These translations commute with propagation. In each coordinate a
difference at scale $bA$ costs $1/(2\sqrt b)$ after extracting
$A^{-1/2}$. On the intermediate cube its relative mass is
$\le2b/1.279$ and the maximum entry doubles. Thus the
root from step $l$ is $23l^{-3/2}$ times at most $.89$ per
such difference. On the profile one, two or three differences
cost $27b$, $700bb'$ or $1400(bb'b'')^{2/3}$ by the
Laplacian bound. Including the final average, at most 580
scales give
\[
 23[518^3+3\cdot27\cdot2\cdot518^2+
 3\cdot700\cdot4\cdot518+1400\cdot125]<4.31e_9 .
\]
Sum $l^{-3/2}$ from $S$ with bound $2.1/\sqrt S$.

Apply the occupation tests before taking late row norms.
A positive test of mean $\le v^2$ on $\Psi$ costs
$6\max(v,e_{-110})$ in rms with one normalized field.
Indeed the compression to $H_L\le8.5$ used above now needs
derivative only $e_{179}$ on radius $2e_{16}$, leaving
$10v^2+e_{-230}$ before removing the field weight.
Let $b=\sqrt{V(Y_0)\rho}$ on the first row. In units of
$5N_A\ell/\sqrt A$ we obtain the following two bounds,
respectively for the near part and the axial hops in the
far part,
\begin{align*}
 &70(60e_{23}+240q_b b+e_{11})\,4e_{-37},\\
 &70\cdot4e_8(e_{-29}e_9+70\cdot6e_{-59}\,64e_{35}).
\end{align*}
Here the axial split at $e_{-10}$ gives the low pair by
volume and $4E_{\rm q}e_{10}<e_{-118}$ on a selected leg.
For two failures or a vacuum subtraction the remaining
allowance is $e_{-18}$. Write $F(v)=6\max(v,e_{-110})$.
Place the failure projection on both vectors before using
Cauchy's inequality. The failed pair costs $bF(b)$ in
place of $b^2$. In the passing block, perform the register
and fermion replacements on both vectors with the same
ancillary space. For a swap $R$ with the empty copy embedded
by $I$, the positive test on the original input is
$I^\dagger(R-1)^\dagger(R-1)I/4$. Thus if the swap costs
$v$ on the original vector it costs at most $2F(v)$
on the field row in the corresponding units. A change of
inactive pattern requires failure on both sides since the
operators preserve the flags. The vacuum scalar multiplies
the original overlap, independent of the orientation.
Average its traceless Lie direction before taking absolute
values. Thus the late rows cost at most
$70^2\cdot6\cdot64e_{35}(240q_b b^2+4e_{28}e_{-90})$,
using $2\sqrt{V(2e_{15})\rho}+(11/7)\sqrt{V(3e_{15})Z}
<2e_{-90}$, with $e_{-19}$ for changes of frame.
Thus, writing $B_0=100A^5g^2$, both placements cost
$<16\cdot24\cdot5(2/837)z_1 B_0\,1.917e_{-9}$.

On the common leg either field can remain after the current
acts. Contract the Lie bracket in turn with the retained
unit row and the inserted row, using fields divided by $\ell$
on $\Psi$. Call the first vector $W$ and the second, integrated
up to time $s$ with measure $dt/A$, $V_s$.
The latter row starts from the signed common path incidence
$L$ with $\|L\|\le14$, $\|L/\omega\|\le5000\sqrt A$
by the step bound and radial integration. Write
$M_{\rm err}=2+4400u_0$ for the field equation error in units $\ell/A$,
allowing 100 per order on the two-field norm 22.
The free derivative costs $22/A$ on the unit row and
$28/A$ on the integral by its endpoints. Hence
\begin{align*}
 \|W\|&\le40,\qquad A\|KW\|\le880+8M_{\rm err},\\
 \|V_s\|&\le40\cdot1.30\cdot5000\sqrt A\,e_{-153}<e_{-60},\\
 A\|KV_s\|&\le1120+1.30\cdot112M_{\rm err} .
\end{align*}
The second line transfers $\omega$ to one field as below.
For the two signed perturbations described above use amplitudes
$\sqrt{800/[40(880+8M_{\rm err})]}$ and $5e_5$, respectively.
The excess is quadratic. The ordered three- and five-field
bounds give $\|H_LW\|<300$, $\|H_L^2 V_s\|<e_8$.
Thus both trials satisfy the first-row tests. For an inserted
vector $X$ and amplitude $c$, subtraction costs at most
$\sqrt{c^{-2}+\|X\|^2}$ by the parallelogram law. This gives
$w_0=\sqrt{40(880+8M_{\rm err})/800+1600}$ and $2.02e_{-6}$, respectively.

Set $b_0'=.8(2/837)24\cdot3\cdot65/.99$ and
$P_0=B_0\sqrt A$. The retained and smooth inserted
currents together cost at most
\[
 b_0' P_0\,4.515064e_{-93}
 (44\cdot2.02e_{-6}+.004w_0 N_A/D_h^2).
\]
The smooth coefficient in units $D_h^{-2}$ is bounded by
$z_1(\pi/32+e_{-30}D_h^2/N_A)+5000\sqrt{D_h/A}<.004$
from the long heat integral, uniform source and low transverse
ball. Above $1/D_h$ a second time integration gives the
primitive at cost $D_h$, leaving at most
$160J_* P_0[50D_h^{3/2}(2+22z_1)/A^2+3z_1/A]<e_{-18}$.

It remains to bound the short gradient. Truncate the point-source
potential at radius $e_{144}$. The omitted $\ell^1$ norm is at
most $6D_h^2\exp(2-e_{144}/(10D_h))$ by the exponential moment
of the heat walk along each signed axis. Denote by $C_h$ the
matter charge smeared with this potential and transported
to $u$, with the external index contracted.

We will need the local charge and current bounds with one or
two fields on $\Psi$. Put either column, divided by $N_A$, on
the left of the ordered product. The site charges commute with
the fields. For the current, moving a field through it costs
less than $e_{-150}$ in the rescaled array. Indeed the second
matter derivative costs $e_{425}$ and the links sharing a
term with a fixed link number less than $e_{162}$, giving
$e_{20}e_{81}e_{425}g^2/\ell$ with room for components and
placements. Each further hit adds a factor at most
$e_{20}e_{81}e_{291}g^2/\ell$.
Commute the smooth cutoff at $8.4$--$8.5$ through the column.
Even the unrestricted norm $e_{136}$ times the original
tail $e_{-233}$ leaves a tail below $e_{-96}$, including the
commutator. Interpolating with the order-15 bound $e_{150}$
leaves less than $e_{-60}$ through order two. On the retained
part each rescaled field costs $\sqrt{8.5/.499}$ up to the
array transfer error. Thus we can use 5 and 22 for one and
two fields times the original column bound. This argument
keeps the full field array even when the site sum is local.

Write $[H_{\rm m},C_h]W=H_gC_hW-C_hKW-[H_{\rm kin},C_h]W$
with $H_{\rm kin}$ the link kinetic term including its
local change. Integrate $H_g$ once, keeping both endpoints.
In units $.208B_0\sqrt{D_h/A}$ the bounds are
\begin{align*}
 &73[800z_1+z_2(17601+80M_{\rm err}\\
 &\hspace{76pt}+1.01(1200\cdot800u_0+1))],\\
 &2859z_2\cdot2\cdot3\cdot5\cdot8\cdot23\cdot22u_0 .
\end{align*}
Here $.208=.8(.52/2)$ uses the potential norm. The first
line uses $400$ on $C_hW$, $8800$ on its row derivative,
$8801+80M_{\rm err}$ on $C_hKW$, and $6\cdot8\cdot5\sqrt{24}<1200$
on the differentiated frame times $800$ for the charge
with two fields. The second counts the incoming links with
strip norm $16\cdot2\sqrt{5/10}<23$. All degree-two terms
sum to less than $.18116$.

\paragraph{Higher currents.}
Each additional field brings a factor $u_0=A\ell$, which
can be much larger than one. To compensate we use the frequency
bounds on several fields at once. At degree $m$ reserve one
position for $J\Phi$. The other $p=m-1$ fields act on $\Psi$.
Including the
choices for this last insertion gives the factor
\[
 S_m=.317(2/837)m A^3gJ_*u_0^p .
\]
Allow 200 for the two color contractions and the test
normalizations. We first sum $m\ge5$, where several fields
can be tested at once.

A binary insertion has at most $6(3+4+4)$ choices of
orientation, path substep, strip or local term off the common
leg, each with multiplier $8/\sqrt{10}$, costing 168.
The common leg adds $3\cdot3$. For $l\le A/100$ the
probability bound tightens to $13.1/l^3$ by counting
intermediate coordinates, and the column sum off the
common leg to $4\cdot2^3$. Summing square roots, using
$500/l^3$ later, costs 8 per choice. This gives
$8(168+9)=1416$. For a selected field the low ball
$\omega\le1/D$ and high inverse $\omega^{-1}$ instead cost
$20/\sqrt D$ and $22\sqrt D$ for $1\le D\le e_{164}$.
Indeed the tail costs $8/\sqrt D$ before the inverse.
Through $D$ sum $6D^{-3/2}$ for the low ball and
$7/\sqrt{\max(1,l)}$ for the inverse split at $1/l$.
Relative to 8 these allow $3/8$ times the respective
factors $7/\sqrt D$, $9\sqrt D$ or, for $4/\omega$,
$34\sqrt D$.

Starting with one field multiply by the current number of
fields and $c_i$ at each increment $1\le i\le8$ ending at
or below $m$. For $m\le8$ use
\begin{align*}
 c_1&=1416,\qquad c_2=31e_{10}/\sqrt{A_-},\\
 c_{i\ge3}&=\begin{cases}
 2e_5(5e_9/\sqrt{A_-})^{i-1},&m\le6,\\
 e_{6-74(i-1)},&m>6 .
 \end{cases}
\end{align*}
Each extra path degree compares an open transport with its
average $F$. Join all vertices of both paths to the same
random point in the intermediate cube by the rounded paths
above. Replacing consecutive edges by the two routes to the
point and back cancels the completed interior portions. Each
coordinate substep sweeps at most one face per edge since
neighboring vertices stay adjacent or coincide.

Through depth eight the paths being compared have combined
length $\le240A$, at most 36 crossings of each coordinate
level and 400 exceptional steps. Indeed we start with
$20.4A$, four crossings and 100 exceptions. At each of
seven further comparisons a prefix to a face or a continued
path adds at most $(1.92+3\cdot8.22)A+10$, four monotone
pieces and three exceptional steps. In round $l+1$ put
$x=l/(3A)$. For $l\ge1$ a given face restricts each starting
coordinate to an interval of length
$(5+1.28Ax)/(1-x)\le5.5l/(1-x)$ by rounding.
Thus at most $1400l/(1-x)$ source edges contribute, using
$3\cdot36(5.5+3)+400<1400$. The mean unsigned face counts
have sum $\le240A$. Bounding their maximum with $500/l^3$
gives norm $\le13000\sqrt A/(l\sqrt{1-x})$ by Cauchy.
At $l=0$ use $700\sqrt A$. Splitting at $3A/2$ gives
$\sum_{l=1}^{3A-1}1/(l\sqrt{1-x})<650$.
Thus the three substeps cost $<e_8\sqrt A$ in all.

For $i=2$ only the first comparison is needed. Use even
$50A$, ten crossings and 200 exceptions. This replaces
$1400,13000,700$ by $500,3600,150$, giving
$3(150+3600\cdot650)\sqrt A<e_7\sqrt A$.
The two possible changes of path, each with one Lie bracket,
therefore cost at most $2\cdot8\cdot1416e_7/\sqrt A$,
leaving room in $c_2$ for the local term $400e_{40}/A$.
Through degree
five use $5e_9\sqrt A$ per change since the linear bracket
costs $8i$ and the higher chord substitutions cost less than
one after division by these powers. Indeed the latter sum
is bounded by $\sum_{j=2}^i\binom ij e_{20j}
(5e_9\sqrt A)^{1-j}$ by polarizing the determinant.
Through eight use $e_{11}\sqrt A$ instead.

We count how many frequencies can be used simultaneously.
At a common vertex detach the inserted branch, which has
its own test $L$. The retained spatial index passes through
unchanged. A final field directly on a detached test can
use that test. At each other binary vertex we can use one
of its two final children, if present. Only the original
root and the higher vertices can leave unpaired indices.
For an increment $i>1$ discard $d_i=i$ positions, increased
to $i+1$ for $i\ge3$ at $m>6$. When discarding only $i$,
we can still use the first inserted field, as follows.

Several occurrences can give the same first inserted label $b$.
At fixed anchor $c$, reversed substep $l$, orientation and insertion type, write $w_o$ for the unsigned incidence weight of occurrence $o$ and $T_o$ for its tensor in the other new slots, including the sign. Put
\[
 K_l(c,b)=\sum_{o:b(o)=b}w_o,\qquad
 U_l(c,b)=\sum_{o:b(o)=b}w_o T_o .
\]
Bound the inner tensors first at fixed outer occurrence. A repeated face duplicates a label by the isometry $\mathbf e_b\mapsto\mathbf e_b\otimes\mathbf e_b$ on basis vectors.
With a uniform bound $\|T_o\|\le B_*$ we have $\|U_l(c,b)\|\le B_* K_l(c,b)$. Since the incidence row has sum at most one, the $\ell^1$ and $\ell^2$ norms in $b$ are at most $B_*$ and $B_*\sqrt{\sup_b K_l(c,b)}$, respectively. Only now Fourier transform in $b$. The supremum and Plancherel estimates above thus apply with the same factor $B_*$. The retained anchor is an injective shift of $c$, preserving the square sum over anchors.

For a final field we can move the frequency projection back to its insertion through free propagation and unchanged indices on the common leg. If the field branches again, count its children at the later vertex instead. After reserving the current, at least $p-1-\sum d_i$ of the $p$ remaining fields are eligible, allowing one for the original root and putting $d_1=0$. At most two belong to any one vertex. We can therefore use at least $r=\max(0,\lfloor(p-\sum d_i)/2\rfloor)$ frequencies at distinct vertices.
For $t$ vertices multiply by $200 S_m z_t$ and the
following factor. With $u_p=9^p$ put $y_p=e_{2p-162}$
for $p\le4$, $y_5=e_{-157}$. For $m=5,6$ use
\[
 (3/8)^r
 \begin{cases}
 u_p,&r=0,\\
 16\sqrt{u_p y_p},&r=1,\\
 49(u_p/2^{544}+94y_p),&r=2 .
 \end{cases}
\]
Here $y_p$ bounds the ordered product of $p$ normalized
fields with one specified field multiplied by $\omega$,
tested against a fixed tensor of unit Hilbert--Schmidt norm. The
equation costs $22e_3\ell+5e_5/A_-+5e_{13}g^2A+e_{140}g
<e_{-161}$ including the divergence, then 100 per spectator
by interpolation. For $p=5$ retain four weighted fields
through the inverse as above. Their source is at most
$4000(1000\ell/.499+1.5e_5/A_-+e_{14}g^2A)+e_{-240}$
by the sixth moment. Multiply by $3.01/.499^2$ to restore
weights and signs. 
For the positive sign on one specified field we need a sharper commutator bound than for an unrestricted array. In the squared norm let $C=W^*T^*TW$, where $T$ is the fixed test and $W$ applies the real tapered frames followed by $\omega$ times the positive-frequency projection on that field. For the ordered products $L,R$ on either side of each matrix entry of $C$, use
\[
 LCR=RCL+[L,C]R-[R,C]L+C[L,R] .
\]
Transposing all labels in the first term conjugates the test and reverses both products. This exchanges positive and negative frequencies while preserving the operator norm of $T$.

For the errors normalize $\|T\|_{\rm HS}=1$. Absorb the frequency weight and projection into $T$ at cost at most four. Let $b_i$ be the Hilbert--Schmidt norm of the slice at a fixed label $i$, including its whole local color block. Then $\sum_i b_i^2\le24\cdot16$. A mixed bracket in $[L,R]$ joins opposite slices, so summing $b_i b_j$ over link--face incidences costs at most $96\sum_i b_i^2$ with no free spatial sum. Each such bracket costs $100g^2/\ell^2$. Allow 25 placements, $9^8$ for the remaining fields and a factor two for further derivatives of the bracket. A bracket of two electric fields costs $100g^2/\ell$ with one field left at the same link. A derivative on $C$ loses one label, costing in total at most
\[
 2\cdot5\cdot3\cdot1000\cdot100\cdot24\cdot16\cdot9^9
 N_Ag^2/\ell < e_{20}N_Ag^2/\ell ,
\]
allowing $1000$ for differentiating up to ten frames and $100N_A$ for the square root of the label count. Together the commutators cost at most $3e_{20}g/100$ in the square, hence less than $e_{-199}\|T\|_{\rm HS}$ in norm after restoring the normalization.

For one selected field split at $D=u_p/y_p$. Before
the factor $3/8$ the low ball costs $7u_p/\sqrt D$ and
the high frequencies $9\sqrt D\,y_p$. For two fields,
partition $(1,4]$, $(2^{-j-1},2^{-j}]$ for $0\le j<544$,
and $[0,2^{-544}]$. In a cell with upper endpoint $1/D$
(take $D=1$ in the first cell), include the partner's
entire lower ball. The two low-ball bounds give $49/D$,
canceling the scale of the inverse $\le2D$ on the higher
frequency. When both frequencies are below $2^{-544}$ use
$u_p$ directly. Otherwise, for each choice of the higher
label combine the orthogonal coefficient rows before
testing. This gives $4\sqrt{545}<94$.
For $m=7,8$ use $2e_p[(3/8)55e_{-61}]^r$.
Indeed with at most three selections, $2a+b\le14$, the
ordered induction retaining $b$ spectators gives
$e_{-122a+b}$. At $a=0$ the fourteenth moment allows
10 per field. At each step two replacements fit the
same length bound and the relative source costs
$e_{14+122}[2e_8\ell+(e_{11}+e_5)/A_-+e_{142}g/100]$
plus $<e_{-16}$ for multiple hits. Use $D=e_{121}$ in
the frequency split. For $m\ge9$ use $c_1=6000$,
$c_{i>1}=e_{6-74(i-1)}$, the same discards as at eight
and factor $2e_{4p-58r}$. The resulting bounds at degrees
$5,6,7,8$ and all later degrees together are respectively
$2.56e_{-5},.128730,2.16e_{-14},5.96e_{-6},2.47e_{-9}$.

\paragraph{The cubic and quartic terms.}
With only two or three fields besides the current we may
need a frequency gain from the current itself. Its transverse
part oscillates under free evolution, but the longitudinal
part is stationary and requires a spatial estimate. For
binary insertions use $B=6000$ per vertex and multiply the
bounds below by $200p!\,S_m$. On distinct vertices a pair
costs $49 B^p F_p$ for two fields and $49 B^p F'_p$ for
a transverse current and a field, where
\begin{align*}
 F_p&=546^2 z_p(u_p/2^{544}+2y_p),\\
 F'_p&=F_p+2\cdot546^2[z_p(p y_p+1000u_p/A_-)\\
 &\hspace{88pt}+2z_{p-1}u_p/A_-].
\end{align*}
Here we sum the two sets of 546 radial cells separately.
For a higher frequency on the current, leave its index
free before pairing with $J\Phi$. Invert its transverse
generator and translate the insertion times together at
fixed duration. The internal propagators depend only on
time differences. Integrating by parts thus leaves $p$
field derivatives, the initial row derivative and the two
end faces of the simplex.

The common leg leaves the retained spatial index unchanged.
Write $G$ for the longitudinal projection of its signed
path incidence. Its divergence is the difference of the
point and uniform endpoint distributions. Thus $G$ is the
gradient of their lattice potential. With
$R_c=1+|c-u|_\infty$ its norm at $c$ is at most $28/R_c^2$
on the working region and $1/R_c^2$ for
$1000\le R_c\le e_{120}$.
Indeed integrate the longest coordinate of the lattice Green
function first. At distance $l>0$ the gradient costs
$\le .70/l^2$ by integrating
$1.12\exp(-1.6l|k_\perp|/\pi)$ over transverse momenta.
Average this also over the uniform source.
The longitudinal projector has kernel bounded by $10/R^3$
for $R\ge6$ by the second difference, with absolute sum
$\le15000$ through $10A$ by splitting the heat integral
at $1,e_6 A^2$ and using $2/t$ per entry in between.

Normalize the projected current by $J_*N_A$. For a lower
bound $x\le N_A$ use the pointwise estimate
$Y(x)=15000\cdot9e_{134}/(xJ_*)$. Sum against $1/R^2$
pointwise through $e_{91}$, then by Cauchy with the
local current norm through $e_{120}$. The resulting bound is
\[
 V_*(x)=27e_{91}Y(x)+
 \frac{8\cdot5e_{21}}{J_*\sqrt{e_{91}}}
 +27e_{120}\cdot200e_{-219}.
\]
Here the local $\Phi$ bound applies inside $2e_{146}$
and the projection from outside costs $200e_{-219}$.
For $R<1000$ or $R>e_{120}$ use
$W_*(x)=27000Y(x)+8e_{-60}$. Thus for $x=1.5e_{256}$
we can use $V_G=V_*(x)+28W_*(x)$.

At degree three put $U_2=75\sqrt{y_2}$ by splitting at
$20/y_2$ with field norm 22. The costs for an isolated
stationary current and one on the retained child of a
split of $G$ sum to
\[
 3z_2 V_G U_2(1416\cdot3/8+168\cdot3).
\]
If it is on the inserted child, add
\[
 3\cdot168z_2[224\cdot26 U_2 e_{-56}
 +380(20e_7 y_2+20\cdot26\cdot224e_{-143})].
\]
Indeed beyond $R=e_{112}$ the norm of the restricted
row $G$ is at most $224e_{-56}$.
On each dyadic shell of radius $l$ inside, the coefficient
has operator and Hilbert--Schmidt norms $\le e_7/l$ and
$26\cdot224/\sqrt l$ by Schur through $l$ and the row
tail thereafter. The inverse frequency restricted to the
retained cube costs $20l$ by radial integration.
A transverse current from this split adds
$3\cdot168e_6 F'_2$ since the two low balls on its children
cost at most $172(756+224)<e_6$ times the inverse square
root of the product of radii in position units. For two
splits off the common leg with an isolated current use
$e_7/\sqrt{A_-}$ on the first matrix and split the other at
$D=e_{120}$. Add
\[
 z_2B[e_7(7u_2e_{-60}+9e_{60}y_2)/\sqrt{A_-}
 +9B e_{-139}].
\]

At degree four the remaining case has two fields from one
split and a stationary current. The current can be isolated
or a sibling of their parent. Add
\begin{align*}
 &F_3[3\cdot14\cdot3\cdot168e_6+
 70000\cdot110e_6\cdot168\cdot172\cdot35]\\
 &+42B^2(7z_3+18z_2)U_3/\sqrt{A_-},
 \qquad U_3=(7u_3+9)\sqrt{y_3}.
\end{align*}
The intermediate row has slices $\le110e_6/R^2$ by
the step count, increasing by $70000$ upon longitudinal
projection by splitting the convolution at $R/2$.
Summing inside and outside the low-ball radius gives
$27+8$. The second line splits the transverse intermediate
field at $1/A$ and integrates once above it.
For each degree include $(p-1)e_{-79}z_{p-1}B^{p-1}U_p$
for transverse primitives of the first common insertion.
The binary totals are below $.254463$ and $.000176$.

For a vertex adding two fields the general coefficient bound is
$e_{14}/\sqrt A$. We can improve it when the stationary current acts on the first inserted field of the common kinetic leg. For a current edge anchored at $c$ put $R=1+|c-u|_\infty$. The directed edge fixes a single starting vertex for its substep. At reversed step $l\ge1$ its probability is therefore at most $(6/1.28)^3/l^3<104/l^3$ by rounding, with $l\ge4(R-3)$. For $R\ge4$ the sum through all steps is at most $52/(4R-13)^2\le96/R^2$. For $R\le3$ use $5+52/16<9$. The retained types and orientations occupy disjoint slices. Including three substeps and the two possible changes of path gives
\[
 .1\cdot3\cdot8\cdot2\cdot8e_7\cdot96<e_{11},
\]
so the coefficient is at most $e_{11}/(\sqrt A R^2)$.
At $1000\le R\le e_{120}$ the incidence sum improves to $6.55/(4R-13)^2+52e_4/A^2<.42/R^2$, giving $.002e_{11}$ in place of $e_{11}$.

The two remaining fields use the unprojected norm 22. The two external color contractions and test normalization cost at most $24\cdot8\le200$. Relative to the overall factor below, this stationary term alone therefore gains
$200e_{11}/(2000e_{14})=10^{-4}$.
Use $V_d=.002V_*(N_A)+W_*(N_A)$, $\eta_j=e_{2j-155}$,
$U'_j=(7e_j+9)\sqrt{\eta_j}$. Splitting the other terms
at $D=1/\eta_j$ and translating times as for $F'_p$ gives
\begin{align*}
 D_3={}&.04(U'_2+700\sqrt{\eta_2}+22V_d/e_4)\\
 &+9[.04(e_5/A+2\eta_2)+200/A]/\sqrt{\eta_2},\\
 D_4={}&30000z_2 U'_3+.04e_9/\sqrt A\\
 &+3z_2(e_6+e_4)\sqrt{\eta_3}.
\end{align*}
Here $\mathbb E|t|/A\le1.30/\sqrt{1072}<.04$.
The orders adding one then two fields and two then one
give $2+3$ parent choices, hence $5B=30000$.
Including the vertex adding three fields the cost is
$2000[e_{14}(S_3D_3+S_4D_4)/\sqrt A+
40S_4e_{-142}]<.043750$.

\paragraph{Measurement errors.}
We next bound the error in replacing the fluctuating background by the measured displacements. We still average the electric and magnetic errors in units $g/\sqrt A$. The norm includes every measurement outcome. To control the change of frame define
\[
 c(U)^2=\tfrac15\sum_{f\subset\{|x-u|_\infty\le2.1A\}}q_f^2,
 \qquad \mathcal G=\{c(U)\le10^6\ell\}
\]
on the original links. At fixed $Z^0$ first apply Plancherel
to the Gaussian excitations. Their coefficient maps are
independent of $\alpha$. Apply all position derivatives,
then change variables from $(Z^0,\alpha)$ to $(U,\alpha)$
and split the resulting norm on $\mathcal G$. No derivative
acts on the indicator.

The complement must be small even with fields inserted.
Let $\mathcal Z_j$ be the full array of ordered products
of $j$ plateau fields $Z_h/\ell$, with $\mathcal Z_0=1$.
Multiplication by $(c/\ell)^{4000}$ inserts 4000 chord
factors on the left in the squared sum. Hence for $j\le82$
the ordered moments of the external minimizer give
\begin{align*}
 \|\mathbf1_{\mathcal G^c}\mathcal Z_j\Psi\|
 &\le10^{-24000}\,.499^{-(4000+j)/2}M_{4000+j}(\Psi)\\
 &<10^{-24000+640+8000}<10^{-15000}.
\end{align*}
Here $M_k(\Psi)\le1.000001\|H_L^{k/2}\Psi\|$ follows
by iterating the two-step estimate and $H_L\ge1$.
Transport on the left has norm at most one.

For clarity, this margin also covers the changed fields
on $\mathcal G^c$. Put $r_\alpha=10^{1.05}g\sqrt A$.
The position support gives $\|\alpha\|\le10^4N_A r_\alpha$
including the enlarged central cube with fewer than
$10^{196}$ real coordinates. Since $\|D_B\|,\|C\|\le4$
by incidence, the full change in the magnetic array in
$\ell$ units costs at most
$8\sqrt{10}\|\alpha\|/\ell<10^{93}$.
An electric derivative either gives a true field through the
bounded differential of the exponential or acts on a
coefficient or window. For $k\le82$ prescribed window
derivatives the relative $L^2$ cost is at most
$(10^6/r_\alpha)^k$ by using the polynomial for the first
four derivatives per coordinate and one box of variation
$78000$ for each further derivative. This allows the smooth
Haar factor as well. Each derivative brings $g^2/\ell$
and at most $10^4 N_A$ in the root sum. Even a derivative
of the affine magnetic array, costing $4\sqrt{10}/\ell$,
then costs less than one. Derivatives of the exponential
and color rotation use the integral of unitary products
with generator insertions. A specified link occurs at
most twice on the two legs. Thus $10^{100}$ per position
suffices including product rules and Gaussian excitations.
The overall scale $2\cdot10^5 A^2$ is below $10^{348}$.
Per added field even $8\cdot82\cdot10^4\cdot1.30 A\ell
<10^{13}$ covers the vertex choices and time.
Thus the complement costs less than $10^{-100}$ in total.

\paragraph{Motion of the oscillator plane.}
The Gaussian comparison uses $C=D_B(1-\Pi)$ and so leaves the
component along the canonical coordinates to be estimated separately.
Suppress the profile index $j$, treating $f,k$ as rows. At links $V$
put
\[
 J(V)=fF_{\rm face}(V)D_B(V)-\sigma k S(V),
\]
where the subscripts on $F$ distinguish face and link transports and
$S(V)$ uses the same coordinate tree as $S$. Since $kS\Pi=kS$,
the linear magnetic discrepancy on this plane before applying the
Gaussian is $\sqrt{10}J(Z^0)\Pi(Z^0)\alpha$. The common rotation of
the external color preserves its norm.

First estimate $J(U)$ on the original links. In comparing
$f F_{\rm face}D_B$ with $fd F_{\rm link}$ we keep the profile
inside the estimate. For a fixed incidence shift the face origin
and differentiated link determine one another. Synchronizing the
paths from adjacent origins, each transverse substep sweeps at
most one face. The matrix of mean unsigned face counts has row
and column sums bounded by 1 and 3900 at each substep. Indeed a
face allows four corners, each with at most three preimages per
coordinate in the variable with the larger interpolation weight.
Averaging over the intermediate cube costs at most the volume
ratio $(4.21/1.279)^3$. Schur's bound over $3A$ rounds gives
$190A$ per axis. Multiplying by $\|f\|_\infty\le10^6/N_A$
gives the factor $A^{-1/2}$ on the chord norm. The local errors
from the four link insertions satisfy the same bound by bounded
incidence. For the remaining term use $fd=\sigma k$ and compare
each path to the tree by joining both to a common random point as
above. This gives $\|F_h(U)-S_h(U)\|\le10^9\sqrt A\,c(U)$.
With $A\sigma\le14$ we obtain
\[
 \|J(U)\|\le10^{17}c(U)/\sqrt A .
\]

The projection itself depends on the displacement when we return
to the original links. Write $w=r_\alpha$, $w'=10^{26}w$.
By Haar invariance the displacements at fixed $U$ are independent
between links, with each block invariant under inversion.
Along a two-leg path the sums of widths and squared widths are
bounded by $11Aw$ and $11Aw^2$, since at most $10\cdot10^{62}$
steps meet the wider windows. Expand $kS(Z^0)\alpha$ about $U$.
The constant tree matrix acts on independent centered blocks.
The wider region contributes at most $10^6\,10^{98}w'/N_A$
per row by the profile bound. In the first variation any occurrence
of the tested link is the first step back toward the center and
gives $[\alpha_e,\alpha_e]=0$. Other terms survive squaring only
in equal unordered pairs of links. The sum of squared widths along
the path and the unit row norm then give an rms bound
$10^6\sqrt A\,w^2$ including all $81\cdot24$ rows.
For the $L^4$ norm separate the two links by a random division
into two sets, retaining each pair with probability $1/2$.
Conditioning on one set and then the other gives the fourth-moment
bound for independent signs twice, at total cost below six including
the two orders. The Taylor remainder costs at most $10^{10}N_A A^2w^3$.
Thus $\|\Pi(Z^0)\alpha\|_{L^4(\alpha\mid U)}\le10^4w$.

Let $a_1=14\ell$, $a_2=196\ell^2$ bound the first two ordered
field norms, allowing a chord on the left, by the plateau moment
bounds above. For the change in $J$ itself, a path visits a link at
most twice. The linear variation thus costs a constant times
$\sqrt A\,w$ in $L^4$ by independent signs. The four letters
of $D_B$ contribute $O(w')$ and the path remainder $O(A^2w^2)$. The tree variation carries the additional factor $\sigma$.
We can therefore use
\[
 V_J=10^{17}a_1/\sqrt A+10^{10}(\sqrt A\,w+w'+A^2w^2)
\]
for the sum of the original row bound on $\Psi$ and the conditional
$L^4$ norm of the change. Using $\|c\Psi\|\le a_1$ on the first
part and H\"older's inequality at fixed $U$ on the second, the error in units
$g/\sqrt A$ is at most $40\cdot10^4w V_J\sqrt A/g<4\cdot10^{-56}$.
On the complement $J(1-\Pi)=f F_{\rm face}C$, so the Gaussian
derivative there costs at most $40\cdot10^{28} A V_J<4\cdot10^{-33}$
by the width $d_1$.

\paragraph{Frame changes and the linear error.}
The external color rotation cancels the leading change on the leg
common to all origins. Write the transport from $i$ through $m$ as
$P_{im}=R_m B_{im}$, with $R_m$ the common leg. Passing the rotation
through the color contraction leaves the first-order frame change
\[
 -\mathbb E_m[R'_m R_m^*(P_{im}-F_i)]-\mathbb E_m[R_m B'_{im}],
\]
where primes denote variation along $\exp(it\alpha)U$ at zero.
The first term gains one chord from the path comparison. For the
second use the $190A$ bound with the profile supremum, now summing
the variances of the independent link variations. In quadratic path
terms the two distinct links must again pair in the square. Repeated
links cost the sum of squared widths directly. Bounding the cubic
remainder by the cube of the width sum gives for each row
\[
 10^{25}\big[(w'/\sqrt A+Aw^2+A^3w^3)a_1+w'\sqrt A\,a_2\big].
\]
For the electric differential the first variation is local, costing
at most $10^{18}(w'/N_A+Aw^2)a_1$ with its remainder. Changing the
frames on the window derivative, restoring the Haar factor and
differentiating the rotation cost together at most
$10^{26}w'N_Ag^2/w+10^8 g^2N_A+10^4g^2$.
For the local magnetic Taylor error subtract the quadratic
mean as detailed below. This gives at most
$10^9(w')^2+48(w')^2a_1+10^{113}N_Aw^3$.
Multiplying by $40\sqrt A/g$ for color, normalization and units,
the two rows together cost less than $1.674\cdot10^{-19}$.

For the electric noise on $k(F_{\rm link}-S)$ the two Gaussian
widths cost at most $40\cdot10^5(10^9\sqrt A\,a_1+10^6Aw)$ in
normalized units by the tree comparison. Moving the curl through
the frames as below, the $C$ terms cost at most
$40(1+\theta^{-1})10^{14}\sqrt A(1/A+a_1+Aw)$.
Both estimates are below $10^{-25}$.

The main cost at linear order is differentiating the windows. With dimensionless position window derivative norm $\le2.25$ and $1/\sqrt{10}<.317$ allow
\[
 \frac{.317(1.001\cdot2.25+.01)}{2\cdot11.22}
 +560e_{-5}+e_{-18}<.037558 .
\]
The second term uses $A\sigma_j\le14$, the Gaussian width $d_0$ and $2\sqrt{24}\sqrt{10}<40$ for conversion and color contraction. The last term covers all the remaining linear errors estimated above.

\paragraph{Quadratic measurement errors.}
For the leg from the field to the intermediate point split the
quadratic coefficient at reversed path length $S_0=e_{-32}A$.
Apply it to the surviving field before estimating noise. Above
frequency $o=e_{-78}$ the far part costs
\[
 2e_5 N_A\ell\,\frac{5 e_7}{\sqrt{S_0}}
 \frac{24 e_{-116}}{o}<.003892388 .
\]
Here $e_7/\sqrt{S_0}$ bounds the Hilbert--Schmidt norm by summing $l^{-3/2}$ past $S_0$, 5 bounds the noise and $24=3\cdot2\cdot4$ allows three projections, reversal of sign and the weight $\omega/4$. The near part gains the fraction $10^{-32}$ in the Schur
bound $10^9/\sqrt A$. For frequencies below $o$, integrate by
parts in the insertion time to move the free generator from the
noise index onto the surviving field, the initial row and the two
endpoints. This gives $(10^9/\sqrt A)o+10^7/A$ for the differentiated
coefficient. On the common leg the inserted row is
$A^{-1}\int_0^t L e^{vD}\,dv$ with $L$ the signed incidence above.
Its transverse norm is at most $11000/\sqrt A$ by the bound on
$L/\omega$, and applying $D$ costs at most $28/A$ by evaluating the
endpoints. The longitudinal tail outside the wider windows is below
$10^{-26}$ by summing the square of the $O(R^{-2})$ incidence bound beyond $R=10^{62}$.
The Gaussian estimate below then gives $<10^{-10}$ for the near
and low-frequency terms together and $<10^{-13}$ for the common
leg. The quadratic position errors cost $<3e_{-9}$, so the first
two orders together cost $<.041451$.

\paragraph{Higher orders in the measurement.}
For a product of fields the powers of $g$ gained by averaging the
displacements depend on whether the frames themselves move.
Expand about the original links. Count as changed each position with
a noise insertion, a changed frame or differential, a magnetic Taylor
error or a derivative on a later coefficient or window. With $s$
changes retain $r_s=\max(0,\lfloor(m-d-s)/2\rfloor)$ frequency gains
through degree 14, where $d$ counts discarded positions. A vertex
with $i=2$ discards only two positions since the outer inserted
field qualifies.

For a specified derivative of the position amplitude the bound
above in units of $\ell$ is $b_\alpha=10^6g^2/(w\ell)$. Even with
the derivative index free we have $10^4N_A b_\alpha<10^{-77}$.
With the frames held fixed at $U$ we can do much better.
In the squared norm of $s$ such derivatives each link must occur
evenly by inversion symmetry. Thus the two lists of derivatives
use at most $s$ links. Choosing these links and assigning the
$24$ directions gives at most $(10^4N_A\,48s)^{2s}$ pairs.
Cauchy's inequality on pairs of coefficient slices and then
taking the square root give
\[
 (b_\alpha\sqrt{10^4N_A\,48s})^s < 10^{-198s},\qquad 1\le s\le82 .
\]
For $k$ Gaussian excitations symmetrization and $\Sigma\ge g^2 C^*C$
give $\sqrt{k!}(3g)^k$ times the coefficient norm, including the
electric and magnetic conversion factors.

When a frame changes, average over paths before taking the
conditional $L^{164}$ norm, sufficient by H\"older for 82 factors.
The square root of the sum of squared mean incidences is at most
48 and the independent signs cost at most $\sqrt{164}$.
Including the external rotation and the quadratic remainder gives
$2\cdot10^8w'+10^{11}(Aw)^2$ per block. The local exponential
differential costs at most $10^6w'$. The same bounds hold for
the law weighted by the square of a prescribed window derivative since
the blocks remain independent and inversion symmetric.

For mixed products we also use a pointwise bound after excluding
a small tail. In the tree calculation above the $L^{2000}$ bound costs
at most $\sqrt{2000}$ on a linear sign sum and $6\cdot2000$ on a
bilinear sum by the same random division. Thus
$\|\Pi\alpha\|_{L^{2000}(\alpha\mid U)}\le10^6w$, also under the
squared derivative weights. The conditional probability of
$\|\Pi\alpha\|>10^{56}w$ is below $10^{-50000}$. The earlier
$10^{100}$ allowance per position then makes this tail negligible,
even using the unrestricted ordered moments. Split the norm only
after differentiation, as for $\mathcal G$.

For an isolated magnetic change, the projection costs
$4[700/A+10^{13}(10^6\ell+Aw)]10^4w/\ell$ on $\mathcal G$
by the tree estimate below. For the rest, expand
$B(Z^0)+D_B(Z^0)\alpha-B(U)$ through second order at fixed $U$.
Before restoring the Haar density the quadratic mean on each face
is a multiple of $B_f(U)$ by $\sum_a T_a^2=24I$. After subtraction
of this mean the covariance vanishes for faces sharing no link.
Thus its contribution to a normalized row is bounded using the
four-link incidence, without a factor $N_A$. In units of $\ell$
allow
\[
 \begin{aligned}
 4\big[&10^{12}(w')^2/\ell + 10^{18}(w')^2\\
 &{}+2\cdot10^{14}N_A(w')^3/\ell +10^6Aw\,10^{-220}\big]
 \end{aligned}
\]
for the centered term, mean, cubic and Haar corrections, and
restoring the frame. In the last term the full magnetic
remainder on the retained set costs at most
$10^{11}N_Aw^2/\ell+\|D_B\Pi\|10^{56}w/\ell<10^{-220}$.
Here the first term bounds the four-link Taylor remainder,
since the sum of fourth powers of widths in the central region is
at most $10^{196}(w')^4\ll N_A^2w^4$.

Together these estimates for one change of frame, differential
or isolated magnetic field are below $10^{-303}$. If a changed
frame or differential is retained, use this bound once and
$10^{-77}$ on each other change. Otherwise bound the removed
magnetic and noise indices by Cauchy's inequality with their
indices free, before applying inversion symmetry to the window
derivatives with frozen frames. These two cases give the powers
$303+77(s-1)$ and $198s$ below. In applying the frequency estimate
to a different, unchanged slot, first integrate the squared
coefficient slices over the displacements at fixed $U$.
In the one-frequency test at degrees three and four the
exchange of the two words can then use the same incidence bound on
opposite slices. Differentiating the changed coefficients at fixed
displacements costs at most
$10^{27}(N_Ag^2/\ell+g^2/\ell^2+g^2/\ell)<10^{-390}$
in the square, by the product rule and the same path incidences.

\paragraph{The curl on a measured field.}
At degrees three and four we need a sharper estimate for one Gaussian excitation. As above, for $p\le5$ normalized fields one factor of $\omega$ on an unchanged field costs at most $y_p=e_{2p-162}$ against a unit Hilbert--Schmidt tensor. This weaker choice at $p=5$ suffices here. Apply the field and divergence equations to this factor, retaining the two-field bound $100$ in the source. For the opposite sign reverse both products in the squared norm, commuting the chosen field past the others before summing its index.

Leave the noise index $j$ free in the time-integrated column
$V$, with the other $p$ positions occupied by the original
ordered fields and their frames. Denote the spatial taper
at $1.995A$--$1.999A$ by $\chi$. The adjoint of the frame
on the free index acts by $\chi F(Z^0)^*$ after the common
color rotation, which is independent of the spatial index
and so commutes with the ordinary curl. We claim that on
$\mathcal G$ the two mismatches
\begin{align*}
 &C\chi F_{\rm link}(Z^0)^*-\chi F_{\rm face}(Z^0)^* d,\\
 &C^*\chi F_{\rm face}(Z^0)^*-\chi F_{\rm link}(Z^0)^* d^*
\end{align*}
have operator norm at most
$h=10^{14}(10^6\ell+12g A^{3/2})+3000/A$.
Here $d$ is the ordinary curl on the covering lattice, with
the taper supported inside the measured cube.

First compare $D_B(U)$ and $d$ through $F(U)^*$.
For each incident pair the four insertions above differ
from the signed tangent transport by at most $5c(U)$.
For neighboring origins synchronize the paths to the same
intermediate point. For each of the two transverse substeps the strip
has mean face counts of $\ell^2$ norm at most 8 by the
step probabilities above. Telescoping and Cauchy's inequality
therefore cost at most $16\cdot2\sqrt5\,c(U)$ in the adjoint.
The reverse comparison has the same bound since the direct
tangent transports are orthogonal. Four incidences per
row and column give $10^4c(U)$ for either operator.

To change to $Z^0$, each frame path has at most $11A$
steps, of which at most $10\cdot10^{62}$ meet the wider
windows by coordinate monotonicity. Each adjoint step
changes by at most $25r_\alpha$ or $25\cdot10^{26}r_\alpha$
there. Including the four letters of $D_B$ gives a bound
$10^6(c(U)+Ar_\alpha)$ for either comparison.
The taper adds at most $4\cdot300/A$.

It remains to remove the oscillator plane in $C$.
For any unit vector in the span of the $k_j$ the filtered
overlap bound at $b=.21A$ gives curl norm at most
$4.45/(.64b)$ on the cube, hence $<700/A$ including the
exponentially small boundary error.
Its pointwise norm, including arbitrary colors and the
tree rotations, is below $10^6/N_A$ by the profile bound
and Cauchy's inequality over $81\cdot24$ rows.
For the tree at $U$, joining adjacent paths sweeps at most
$6A$ faces. A given face occurs in at most $10^5A^2$
such strips. Indeed sliding the extra step past successive
axes fixes its coordinate level, leaving two coordinates
with fewer than $5A$ choices each, and bounded choices of
axis, corner and sign. Cauchy's inequality along each strip
and summation of squares thus cost a factor
$\sqrt{6A\cdot10^5 A^2}\,10^6/N_A<10^9$
on the chord norm before adjoint conversion and incidences.
Returning to $Z^0$ by the same path estimate gives
\[
 \|D_B(Z^0)\Pi\|\le700/A+10^{13}(c(U)+Ar_\alpha).
\]
This also bounds its adjoint and proves the claim since
$Ar_\alpha<12gA^{3/2}$.

For singular value $s$ of $C$, the last term in $\Sigma$
bounds the magnetic noise in units of $g$ by $\theta/2$
for $s\le\theta^2$ and $s/(2\theta)$ above. The electric
bound in the same units is
$(d_0+d_1)/g+(1+\theta^{-1})s$, with $(d_0+d_1)/g<\theta$.
Including the reciprocal field normalizations, the excitation
on $\mathcal G$ divided by $g$ thus costs at most
\[
 4\big[\theta\|V\|+\theta^{-1}(h\|V\|+\|D_j V\|)\big].
\]
Both occurrences of $V$ are the same column before the
noise map. After taking out $h$, extend the norms on the
right to all links and windows. This keeps the frequency
estimate on unchanged fields in both terms. For the free
generator $D_j$ on index $j$, translate all insertion times
together before changing frames on the other fields.
Internal propagators depend only on time differences and
the translation is tangent to the internal faces of the
ordered simplex. This leaves two endpoint integrals divided
by $A$, the initial row derivative and free derivatives on
the other fields.

To sum through degree 14 start at $(m,t,d)=(1,0,0)$ with weight one. For $1\le i\le\min(8,14-m)$ add the weight times $mc_i$ at $(m+i,t+1,d+d_i)$, with $(c_i,d_i)=(1416,0),(1257\cdot10^{-77},2),(10^{6-74(i-1)},i+1)$ for $i=1,2,>2$, respectively. At $m=3,4$ multiply each weight for one Gaussian excitation by
\begin{align*}
 8000m\sqrt A\,u_0^p\bigg[&(\theta+h/\theta)z_t F
 +\frac{p y_p z_t}{\theta}\\
 &+\frac{20^p(1000z_t+2z_{t-1})}{A\theta}\bigg],
\end{align*}
where $p=m-1$ and $F=6\sqrt{9^p y_p}$ if $r_1>0$, $e_p$ otherwise. The terms bound the tensor, surviving field derivatives, and row and endpoint contributions. At these degrees use $2e_5 A^2 u_0^p z_t$ times
\[
 \binom ms(20s)^s e_m(e_{-198s}+e_{-77(s-1)-303})
\]
for $s\ge2$ changes. The second term allows a changed frame or differential. For one other change use instead $100m e_{-303}$ times $(7e_m+9)\sqrt{y_m}$ if $r_1>0$, $e_m$ otherwise. At degree four the single Gaussian, other single and multiple changes cost $<.004533557,.000043248,.000147778$, respectively.

For $5\le m\le14$ keep the prefactor $2e_5 A^2 u_0^p z_t$, $p=m-1$. For $s\ge2$ replace $e_m$ in the binomial bound by $e_{4m-58r_s}$. A single change other than a Gaussian excitation costs $100m e_{-303} e_{4m-58r_1}$. One Gaussian excitation costs $3m e_{-258}$ times $e_{4p-58r_1}$ since $g/\ell<e_{-258}$. At $m=5,6$ replace this last frequency estimate by
\[
 \begin{cases}
 e_p,& r_1=0,\\
 (7e_p+9)\sqrt{\eta_p},& r_1=1,\\
 49\cdot546^2(e_p/2^{544}+2\eta_p),& r_1=2 .
 \end{cases}
\]
Here $\eta_p=e_{2p-155}$ suffices for one derivative. The second line splits at $1/\eta_p$, the third uses the two radial sums as for $F_p$.

For degrees 15--82 take $c_1=10^4$, $c_i=e_{6-74(i-1)}$, $d_i=i+1$ for $i>1$. Replace $z_t$ by $1.30^t/t!$ and use the weaker count $\max(0,\lfloor(m-d)/2\rfloor-s)$ in place of $r_s$. The measured products at degrees four and eight cost $<.00472459,.000005852$ respectively. From degree three onward the total is below $.004731$.

\paragraph{Stopping the expansion.}
The last interaction in the ordered remainder acts on the original state. We bound it before introducing the measurement windows. Use the degree-82 recursion just given, now starting with $c_1=e_4$ even at the first step. At degree $m$ sum the weights with $1.30^t/t!$ and $e_{-58\max(0,\lfloor(m-d)/2\rfloor-s)}$ to obtain $W_{m,s}$, where $s$ counts exceptional leaves. Set $a_m=\min(8,82-m)$, $E=e_{11}\sqrt A$ and $\sigma=g^2/\ell$. With a common factor $2000\cdot1.30 A(\sqrt A\ell/g)u_0^{m-1}$, the bounds are
\begin{align*}
 &m e_6\ell(E\ell)^{a_m} e_{4(m+1+a_m)} W_{m,1},\\
 &e_{14}g^2 A e_{4m}W_{m,2},\qquad
 e_{16}\sigma e_{4(m-1)}W_{m,2},\\
 &e_{12}\mu g^2(1+e_4\ell)e_{4m}W_{m,1},\\
 &m^2 e_{508}N_A\sigma^2 e_{4(m-2)}W_{m,2}.
\end{align*}
Omit the third and fifth terms at $m=1$. In the first line we mark the parent and stop the path expansion at the first omitted degree, using full plaquette chords for its remaining arguments. This costs $e_6 E^{a_m}$ with at most 83 fields. The second line covers two derivatives on the frames or a momentum acting on a local coefficient to its right. Two frame derivatives require at most $82\cdot12A$ path visits and $82\cdot4$ matches per visit. For a local hit there are four incident faces and 24 generators. Additional hits cost at most $e_{12}\sigma$ each before losing a frequency gain. The next line bounds the change of the field equation due to $\mu L_u$.

The last line counts two or more matter derivatives. For $j\ge2$ specified hits the column norm is at most $100N_A e_{134+(291+81)(j-1)}$. Each additional derivative costs $e_{291}$ and the square root of the number of links in its support costs at most $e_{81}$. The $j=2$ estimate therefore uses $e_{508}$. The ratio for each further hit is at most $82e_{372+58}\sigma<1/82$, so $m^2$ covers the sum starting with $m(m-1)$ choices. All five terms summed over degrees cost less than $e_{-30}$.

As $g$ decreases at fixed $A$, $\ell/g$, $\mu g^2$, the window widths divided by $g$ and $\Sigma/g^2$ stay constant. Retain the first field even in spatial tails to cancel $1/g$ from normalization. Each further propagated field brings $A\ell$. The commutator factors $g^2/\ell$ and $g^2/\ell^2$ decrease or stay constant.

\paragraph{Excluding a charged minimum.}
The putative gap $\Delta$ would suppress both members of each canonical pair. The displacements may be large, but at fixed measurement labels they are just numbers. Denote them in units $g\sqrt{\sigma_j}$ by $q_{ja},p_{ja}^0$. Since the errors sum to $<.709$, the gap would imply on the same normalized state $v$ for all 81 pairs
\begin{align}
 \tfrac12\sqrt{A\sigma_j}\Big(&\Big\|\sum_a(Q_{ja}+q_{ja})v_a\Big\|\notag\\
 &+\Big\|\sum_a(P_{ja}+p_{ja}^0)v_a\Big\|\Big)<.71 .
 \label{eq:contracted-columns}
\end{align}

The contraction over colors permits cancellations. To bound them, form $b^\dagger=(Q-iP)/\sqrt2$. Each complex shift $(q-ip^0)/\sqrt2$ is removed by a phase-space translation, the same for all input components in that fiber. For $m$ rows and 24 colors define $(Tv)_j=\sum_a b^\dagger_{ja}v_a$. Commuting the annihilators to the right gives $T^\dagger T=m\mathbf1+J$, where
\[
 (Jv)_b=\sum_a E_{ab}v_a,\qquad
 E_{ab}=\sum_j b^\dagger_{ja}b_{jb}.
\]
At fixed boson number $J$ commutes with $E_{ab}+e_{ab}$ for color matrix units $e_{ab}$. Choose a highest-weight vector in each eigenspace and let $b$ be its last nonzero component. For $a<b$ the $a$ component of the raising equation gives $E_{ab}v_a=-v_b$. At most 23 terms subtract $v_b$ and $E_{bb}\ge0$. Thus $J\ge-23$ in every number sector and hence on the full space.

For $m=81$ the squared output norm weighted by $A\sigma_j$ per row is therefore at least $8.4(81-23)$. The triangle inequality and Eq.~\eqref{eq:contracted-columns} bound it above by $162(.71)^2$, a contradiction. Thus all minimizing states are singlets and Eq.~\eqref{eq:unrestricted-charge} holds for every list $i$.

\paragraph{From energy to local fields.}
We now use the charge bound to control rare large fields locally. For $F=|p_e|$ or $q_p$ and physical projector $\Pi_D=\Pi_{\le D}$ of the original theory we show
\begin{equation}
 \|F^j\Pi_D\|\le f^j,\qquad 1\le j\le J .
 \label{eq:band-rough}
\end{equation}
Here $D=3\times10^{-44}>.9975\gamma$, $J=10^{32}$ and $f=.36\times10^{-362}$, uniformly in $n\ge10^{174}$ and $g\le10^{-X}$ with $X=424$.

First bound the rms fields in a physical ground state $\psi$ of each modified Hamiltonian $H_i$. Put $H=H_i-E_i$, $P=\sqrt{.1}\,p$, $B'=\sqrt{10}B$ in the $\operatorname{tr}/5$ metric. Let $m$ be the largest rms of $|P|$ or $\sqrt2q_p$. We have $|B'|\le\sqrt2q_p$ and, by expansion about identity, $q_p\le\sqrt5|B|+100q_p^2$.

Each additional subtraction $\lambda F^2/g^2$ lets us control one more factor of $F$. Suppose $|p_e|,q_p$ have rms below $10^{-b}$ for the current list and every one-term extension. Testing $H_i$ in the new ground state bounds the drop in energy by $\lambda10^{-2b}/g^2$. Apply Eq.~\eqref{eq:unrestricted-charge} for the extension to $Y\psi$ with $Y$ a momentum or traceless magnetic component. This state carries at most one adjoint charge, so $\mathcal P\le1.5\lambda$ there. Its energy form $\langle[Y,[H,Y]]\rangle/2$ is at most $10^{20}g^2$ from four incident faces or edges and the matter Hessian $10^{425}g^4$. Hence
\begin{equation}
 \|FY\psi\|^2\le(10^{-2b}+10g^2)\|Y\psi\|^2+
 10^{20}g^4/\lambda .
 \label{eq:field-ordered}
\end{equation}
This also holds for real and imaginary entries of $U_p-1$ since their trace component carries no charge.

\paragraph{Replacing a cube.}
An energy density bound alone would allow all the energy to concentrate in one region. We replace the interior of a cube, paying to match its boundary fields. Balancing this cost against bulk fluctuations gives $B_*=(8X+137)/16$, $r=2\lceil10^{B_*}/2\rceil$, $w=(B_*-46)/2$ and $W=10^{-w}$. For comparison, on the whole torus the packet trial with neutral matter bounds the gauge energy multiplied by $g^2$ by $18410n^3g^2$, including $13000g^2$ per site to change the matter.

Cut at radius $l$ about $z$, set $R_l=2\lceil.51l\rceil$ and take a layer of thickness $b_s=\lfloor1.37\cdot10^{-10}r\rfloor$. Let $I_l$ be the original scaled gauge energy at inward depths $[-.01,.58]b_s$, including fixed support enlargements, and $D_l$ the scaled electric energy on crossing links. With $C=2.9\cdot10^9$, $C_m=5.5\cdot10^9$, $D_f=7\cdot10^5$ and $\eta=10^{-(2G+168)/3}$ we obtain
\begin{align}
 H_z(l-2b_s)&\le(1.25C+10^7)I_l+160D_f b_sD_l\notag\\
 &+10^{-20}H_z(R_l)+5.52 C_mR_l^2/b_s^3\notag\\
 &+10^{20}R_l^2\eta^2+220000 R_l^3 g^2.
 \label{eq:field-cut}
\end{align}
The first two terms pay for magnetic interpolation and electric flux, respectively. We use the same replacement twice. With the parameters of the search before Gauss projection it bounds the energy density needed to screen charge. Here it bounds the energy available to concentrate in a smaller region. In both cases $\lambda g^2\le\eta^3$.

\paragraph{Matching the magnetic field.}
Even flat links can have large logarithms. To interpolate cheaply to identity we choose a gauge using measured link values. Measure interior and crossing links with radial tents of widths $g$ and $\eta$, respectively. For $U=\exp(i\xi)V$ about center $V$, use phases $J_{ij}\cdot\xi/g^2$ for all momenta $J_{ij}$ on link $ij$. For a tent $\chi$ of unit Euclidean norm and Haar density $j$ use amplitude $\chi/\sqrt j$.
Plancherel with $dJ_{ij}/(2\pi g^2)^{24}$ and Haar integration over $V$ resolve the identity after division of the measure by $\int\chi^2 j\,d\xi$. Retain the conditional exterior state and boundary centers. In the chosen gauge interpolate link logarithms linearly to zero between inward depths $.252b_s$ and $.322b_s$.

A gauge chosen independently at each vertex would spoil the interpolation. We build neighboring frames from the same random vectors, averaging over larger cubes where the field is flatter. Set $b=b_s$, $R=R_l$, $c_p=q_p/\sqrt5$ and let $I$ sum $c_p^2$ over the measured strip. At each vertex take the first integer radius $j$ for which $j$ times the sum of $c_p^2$ in its cube reaches $3.6$, capped at $10\lfloor .25b/10\rfloor$. Assign independent standard complex $5\times4$ Gaussian matrices to sites. Transport them to each vertex along synchronously rounded rays, crossing coordinate midplanes in time order and breaking ties by a fixed axis order. Sum with a unit $\ell^2$ tent of radius $\max(1,\min(j-1,\lceil .9j\rceil))$ in maximum distance. The four orthonormal columns of the polar factor determine a fifth by the condition of unit determinant. Use this frame as the local gauge.

Let $a_e$ be the Frobenius length of the shortest traceless link logarithm in this gauge and $d$ the rms difference of neighboring Gaussian sums after transport. The interpolation error in a plaquette chord is quadratic in the link logarithms. For the magnetic energy we therefore need a fourth moment. We show $\mathbb E a_e^4\le Ld^4$, with $(L,U_*)=(1230,1)$ here and $L=1450U_*$ in the search. The polar factor can vary rapidly near a singular matrix. The least singular value of a standard matrix falls below $t$ with probability $\le5t^4$, so cutting at $d/(1000U_*)$ costs only a logarithm in the fourth moment. The tent centroids give $d>1/b$, and $\ln(1000U_*b)\le883U_*$. For $d<1.6$ discard segments between sums with speed above $100U_*d$ and test $\lceil10^5 U_*^2\rceil+1$ points. Reject below singular value $2d/(1000U_*)$ at grid points.
The union bound and Gaussian tail $2^{20}e^{-5000U_*^2}$
for velocities cost $<d^4$ since $a_e^4\le2500$. For larger $d$ this last bound suffices. If both radii are below 100 then $d>.01$ permits $520U_*$ in place of $L$.

For $d<1.6$ let $\sigma_1\le\cdots\le\sigma_4$
be the singular values along the segment. For a standard
matrix their squares $x_i$ have density proportional to
$e^{-\sum x_i}\prod x_i\prod_{i<j}(x_i-x_j)^2$.
Integrating the smallest one or two gives tails $5t^4,.35t^{12}$
for $\sigma_1,\sigma_2$ below $t$. At each fraction $v$ the
column covariance is identity minus $v(1-v)$ times the
difference covariance, of trace $d^2/4$. Thus $a=1-d^2/16$
bounds the determinant from below. Regress velocity on
position. In singular bases the polar derivative on velocity $Z$
has entries $(Z_{ij}-\bar Z_{ji})/(\sigma_i+\sigma_j)$ and
$Z_{5i}/\sigma_i$, completed by skew symmetry and trace zero.
The regression coefficient has Frobenius norm $\le d/(2a)$,
so drift costs $c=5/(4a^2)$ in units $d^2$ of squared speed.

The shortest logarithm is no longer than the path of completed frames. Apply Jensen along retained paths, then keep only the
fixed-time singular cutoff. In the independent Gaussian
noise isolate the first diagonal, its trace compensation
and entries $15,51$. After density comparison, the fourth
moments of this part and the rest cost $1/(16x_1^2),32/x_2^2$
in units $d^4$, by averaging the first column over three of
ten real coordinates and bounding the rest by
$2\|Z\|_F/\sigma_2$. The cubic first part against the rest
averages to zero by independence of columns. By Cauchy and
integration of the tails, with $h=\ln(1000U_*/d)$,
\begin{align*}
 d^{-4}\mathbb E a_e^4\le{}&1+c^2+a^{-4}\big[(1+20h)/16\\
 &+32\cdot1.18+6\cdot1.415\cdot7.1\\
 &+2\cdot13.46\cdot2.85+6c(1.5+4\cdot1.07)\big].
\end{align*}
Use $h\le12U_*$ for $d\ge.01$ and $800$ or $930U_*$ otherwise.

We next sum over links. The neighboring Gaussian sums differ because the weights and the parallel transports both change. For the weights we pack disjoint cubes where the threshold is first reached. For the transports we count the plaquettes swept between neighboring rays. Measure $D$ between the link and face midpoints in maximum norm, and $l$ to an endpoint of a ray from the nearer end of the link. For $D\ge1$ at most $(l-D+1)(1+l/D)(1+2l/D)$ endpoints through distance $l$ use the face. Indeed the rays differ by at most one step along the link axis. At a crossing of a transverse midplane their separation determines whether the strip includes that face.

Let $j$ be the larger endpoint radius, $s'$ its tent radius and
$\omega=520U_*/L$ if $j<100$, one otherwise. For unit tents
$p,q$ at the ends of the link, write
\[
 d^2=20\Big(\|p-q\|^2+\sum_xp_xq_x c(x)^2\Big).
\]
Here $c(x)$ is the Frobenius chord of the holonomy around the strip to $x$ divided by $\sqrt5$. The factor 20 counts the four columns of length squared five on average. For $j\ge10$ the weighted square
$\omega(20\|p-q\|^2)^2\le(13.5/j)^4$ follows by shells using
tent norm square $.8s'^3+2s'/3-7/(15s')$ before normalization.
At capped starts of positive edges use $9.1$ instead of $13.5$ since adjacent
tent radii agree. Pack disjoint uncapped cubes in increasing
order of starting radius. At distance $l$ from the first
intersecting selected center of radius $u$,
$j\ge\max(u,l-u)$. Summing $j^{-4}$ costs $130/u$ per
direction, using $(4.1)^3+26\cdot7/3$ for $u\ge10$
and $.60(125+26\cdot7/3)+26\cdot37/81$ otherwise.
For $u<10$ the factor $.60$ through distance $4u$ follows by direct
tent summation for $10\le j<100$ and $a_e^4\le2500<.60 L(13.5/j)^4$ below ten.

For $j\ge10$ layer integration of the endpoint count gives
$\sqrt\omega\sum p_xq_x\le.275/D^2$ over strips crossing the face.
Indeed at $z=D/s'$,
\[
 \frac{2\sqrt\omega\int_z^1(1-t)(t-z+1/s')(t+z)(2t+z)\,dt}
 {.8(1-1/s')^{3/2}}\le.275
\]
using $s'=9,90$ in the two ranges. Inside distance one
set $D=1$ and use $.5$ by the fixed transverse sign.
The chord $c(x)$ is at most the sum of the face chords on its strip. Along each strip $\sum D^{-3/4}\le8(s')^{1/4}$.
Apply Cauchy there and then use $\sum c_p^2\le3.6/(j-1)$
in the cube. This leaves weights $D^{-5/2}\sqrt{s'}/(j-1)$.
A vertex of a used face has radius $u$ between $s'/9$ and
$19s'/9$. Through $9u$ the two orientations cost
$116\sqrt{9u}$ in inverse powers, using $24l^2+8l+2$ positions
per shell and weighting the inner two by $(.5/.275)^2$.
Thus the coefficient of $I$ before $2L$ is bounded by
$390\cdot13.5^4/3.6+3.6(160\cdot.275)^2\,116\sqrt{19}$.
At most $5.5R^2 b$ taper edges give the cap coefficient
$5.5(9.1/.249)^4$. This gives
\[
 \sum_e\mathbb E a_e^4\le2L(7.2\times10^6 I+10^7 R^2/b^3).
\]
It remains to bound the curvature along the interpolation. First multiply the four link logarithms on a face by a common fraction and exponentiate. Let $F$ be the oriented four-link
product and $h=\|1-F\|_F$. Conjugate the four velocities
to the left and diagonalize $F$. In
$hh''=-\operatorname{Re}\operatorname{tr} F''-(h')^2$
the summed diagonal velocities $iz_j$ contribute at least
$-\sum_j\sin^2(\theta_j/2)z_j^2$ by Cauchy, with eigenangles
$\theta_j$. Tracelessness gives $z_j^2\le.8\sum z_i^2$.
The largest two absolute half-angle sines $a,b'$ thus give
loss per $\sum z_i^2$ after division by $h$ at most
$(.8a^2+.2b'^2)/(2\sqrt{a^2+b'^2})\le.4$.
For an off-diagonal pair choose lifts $v\pm w$ with
$\cos v\ge0$ and $0\le w\le\pi$. After extracting $2\cos v$
the four-velocity form has diagonal $\cos w$ and upper entries
$e^{-iw}$. Its eigenvectors $(1,z,z^2,z^3)$, $z^4=e^{2iw}$,
give minimum eigenvalue $-\sin w\cot((\pi-w)/4)$.
As $h^2\ge4\cos^2v(1-\cos w)$ this costs at most $\sqrt2$
per squared Frobenius speed. At zeros the derivative jump is
nonnegative. Thus $h''\ge-1.6\sum a_e^2$, giving
$h/\sqrt5\le c_p+.09\sum a_e^2$ by interpolation. Using the midpoint of the extreme fractions on a face, the remaining change per edge is $\le a_e/(.14\sqrt5 b)$. Varying the fraction thus adds $.006\sum a_e^2+1704/b^2$. Squaring with weights $.02,.92,.06$ and counting four faces per edge gives a frame with cost $\le CI+C_mR^2/b^3$, including the two holonomies below.

\paragraph{Carrying the electric flux.}
Gauss's law requires a divergence-free continuation of the boundary flux into the cleared layer. A covariantly constant adjoint field would constrain the flux through the boundary. We remove this obstruction with two holonomies that commute with no common nonzero traceless matrix. Tile the layer by boxes of side $b$ to $1.01b$. In the cleared middle third start at each point of a cube of side $d_0=\lfloor b/100\rfloor$, go $\pm4d_0$ steps along axis 2, then $d_0$ along axis 1 and return around the rectangle. Place $d_0$th roots of the clock and shift matrices $\operatorname{diag}(1,\zeta,\ldots,\zeta^4)$ and $\mathbf e_i\mapsto\mathbf e_{i+1}$ (cyclic), $\zeta=e^{2\pi i/5}$ on the segments parallel to axis 1 after the positive and negative excursions along axis 2, respectively. Keep each root constant on the union of these segments over all starting points, tapering its logarithm to zero over the next $d_0/2$.

For unit traceless matrices the squared changes under the two conjugations sum to at least $2-2\cos(2\pi/5)>1$. Cauchy's inequality along the loops bounds the squared adjoint field summed over bases by $200d_0^2$ times the squared covariant gradient summed over links. Joining the box to a uniform base by coordinate paths and summing over faces gives the corresponding boundary bound with factor $D_f b$. Indeed path length is $\le3.03b$ and each edge has mean multiplicity $\le1.01b\cdot102^2$. The box coefficient in units $b^2$ is $T=2\cdot3.03\cdot1.01\cdot102^2+2\cdot102^3\cdot200/10^4$. Averaging along normals gives $3(2T+2.02)+1<D_f$ including crossings. Thus pairing the prescribed flux with a boundary value defines a bounded functional of the covariant gradient. Its representing link field has the required flux and vanishing interior divergence by summation by parts. Differentiating crossing tents bounds its mean total squared momentum $M_J\le D_f b(41D_l+3\times10^{10}R^2g^4/\eta^2)$.

We must now realize this electric field without choosing a preferred frame at any interior vertex. Prepare width-$g$ packets at the new centers $V_{ij}$ and average their probability over interior Haar rotations and independent width-$\eta$ rotations at exterior endpoints. Encode the extended momenta $J_{ij}$ by multiplying the square root of this probability by a phase of argument
\[
 \sum_{ij}\mathrm{Im}\operatorname{tr}
 (J_{ij} h_iU_{ij}h_j^\dagger V_{ij}^\dagger)/(5g^2).
\]
The complex matrices $h_i$ minimize $\sum_{ij}|h_iU_{ij}-V_{ij}h_j|^2$ with exterior value $\mathbf1$, so that $U_{ij}\mapsto k_i U_{ij} k_j^\dagger$ at interior vertices sends the unique minimizer to $h_i k_i^\dagger$ and leaves the phase invariant. Uniqueness follows because a covariantly constant difference with zero boundary data vanishes. Undoing the rotations bounds the residual norm by $10^4 B_{\rm res}$, where $B_{\rm res}^2=R^3g^2+R^2\eta^2$. Differentiating the normal equation gives $\|\dot h\|_\infty\le10^5\|\dot U\|_2$ by integrability of the inverse lattice Laplacian in three dimensions. Zero divergence cancels terms differentiating $h$ up to this residual. The phase adds at most $.201 M_J$ in scaled kinetic energy.

At exterior endpoints the charge can change. Subtract the same
measured flux from input and output derivatives. In each representation
$\sigma$ under conjugation of the packet map, tensor duality bounds
the increase in $1.5d$ by $.75L_\sigma$. Cauchy's inequality bounds
the cost by the norm of the commutator with the generator times the
norm of the map on the square root of the gauge-averaged input density.

We must sum the separate norms of the endpoint errors at fixed packet
labels. To see why this need not cost another factor of the boundary
area, apply $\exp(itZ_z)$ at each exterior endpoint $z$, with $Z_z$
traceless and Hermitian. Absorb this transformation into the
boundary data of the minimization. The links are now fixed and the
boundary data vary with $\dot h_z=iZ_z$. With
$A_{ij}=h_iU_{ij}-V_{ij}h_j$, differentiating the matrix multiplying
$J_{ij}$ in the phase gives
\[
 \dot h_i h_i^\dagger+V_{ij}h_j\dot h_j^\dagger V_{ij}^\dagger
 -\dot h_i U_{ij}A_{ij}^\dagger+A_{ij}\dot h_j^\dagger V_{ij}^\dagger .
\]
In the imaginary part of the trace the first two terms contract with the
divergence, zero in the interior and precisely the subtracted flux
at the boundary. To sum the errors by duality, allow a separate
test $Z_z(U)$ at each endpoint with $L^2$ norm at most one in the
packet probability measure. The normal equation extends $iZ_z$
harmonically into the cube. At each vertex $\dot h_i$ is an average
of the boundary values transported on the two sides by unitaries
along a simple random walk stopped at its first exit. The exit
probabilities are independent of $U$ and sum to one. Thus
$\|\dot h_i\|_{L^2}\le1$ separately at each vertex.
Cauchy's inequality on the last two terms, first in the packet
measure and then over links, bounds the sum of scaled flux
errors by $20\|J\|_2\,10^4B_{\rm res}$ before averaging the labels.

The width-$\eta$ tents cost $O(g^2/\eta)$ per endpoint,
differentiating the exterior rotation in the prepared probability.
The logarithmic differential in the crossing packet differs from
its value at the center by $O(\eta)$. Summing in quadrature on
crossing links and using Cauchy's inequality over at most $100R^2$
endpoints thus costs $O(R\eta\sqrt{H_z(R)})$ besides the tent terms. Allowing also the center penalty $101$
at each endpoint, the extra penalty is bounded by
\begin{align*}
 \lambda\big[&10^{15}R^2g^2/\eta+10^{10}R\eta\sqrt{H_z(R)}\\
 &+10^{10}B_{\rm res}\sqrt{M_J}+10100R^2g^2\big].
\end{align*}
The first term is $\le10^{15}R^2\eta^2$. Apply Young's inequality to mixed terms, separating surface and volume in $B_{\rm res}^2$. Measurement contributes at most $1.1c_p^2+176g^2$ per internal face. On mixed faces the displacement is at most $40\eta$, giving a total bound $2I_l+10^{14}R^2\eta^2$. Preparation adds at most $4g^2$ per face. There are at most $50R^2 b$ measured faces and $28R^3$ links or faces of either kind. Thus $5.05\cdot1.1/4.99<1.25$ gives the factor multiplying $CI_l$. Since $Cb/R<.82$ the bulk cost including matter is below $220000R^3g^2$. This proves Eq.~\eqref{eq:field-cut}. Before projection use the tile estimate for matter in place of its full norm.

To pay for the boundary with the energy removed farther in, average cuts from $l_0=\lceil.501r\rceil$ to $l<\lfloor\min(10r,.32n)\rfloor$ with weights $(1-u)u^{l-l_0}$, $u=\exp[-1/(.313r)]$. Assign the remaining weight to the endpoint energy. Every measured term lies outside the core of radius $r/2$ and occurs at most $.591b_s$ times in $I_l$ and once in $D_l$. Its weight per cut is $\le1.001/(.313r)$ times its coefficient on the left. This absorbs the strip at a fraction below $.994$, leaving the full core energy.

Cover the enlarged cubes by $23^3$ translates of the core. The endpoint costs at most $.001$ times the maximum core energy or $.232$ times the whole-torus estimate at $n=3r$, by maximizing $t^3e^{(.502-.96t)/.313}$ for $t\ge1$. The second and third moments of $R_l/r$ are below $.795,.897$ by comparison with $1.021(.502+.313t)$ for a mean-one exponential $t$. Thus
\begin{equation}
 H_z(r/2)\le1.51\cdot10^{-6}W^2\min(1,(n/3r)^3),
 \label{eq:field-shell}
\end{equation}
using the whole-torus bound directly for $n\le3r$.

\paragraph{The stress tensor on smaller balls.}
To rule out concentration inside the cube we use a local dilation. Stationarity of the momentum density relates the field energy in a ball to the stress near its boundary. Let $A_z$ sum the mean squares of $P,B'$ at $z$, $R=|z-o|$ the Euclidean distance from site $o$. We choose the weight of the dilation to be constant in the core and fall nearly as $1/R$ before the outer cutoff. For exponent $S$ chosen below, outer radius $s=\lfloor.495\min(n,10^S)\rfloor$ and core radius $N\ll s$ put $T=(N/10^S)^{.9999}W^2$. Use the dilation $a=(z-o)f$ with weight
$f=\chi^2(R/s)e^{-.9999\Phi(\log(R/N))}$.
Take $\Phi(t)=0,25t^2,t-.01$ on successive intervals separated by $0,.02$. With $\chi(0)=1$, the negative derivative of $\chi^2$ rises linearly from zero at $.02$ to $25/24$ at $.04$, stays constant through $.98$, then falls linearly to zero at one.

For covariant forward shift $V_i$ put $D_i=V_i-1$, $M_i=(1+V_i)/2$ and $B_{ij}=\epsilon_{ijk} B_k$. The time derivative of the smeared momentum $\sum_{ij}\operatorname{Re}\langle M_i p_j,a_i B_{ij}\rangle$ vanishes in $\psi$. Its leading terms follow from the lattice Maxwell equations
\[
 \dot p_j=10\sum_kD_k^*B_{jk},\qquad
 \dot B_{ij}=.1(D_i p_j-D_j p_i).
\]
Gauss's law and the cyclic plaquette identity control the two divergences. With $u=e^{-.9999\Phi}$, $e=uR|\partial_R\chi^2|$ and radial unit vector $v$, the derivative matrix of $a$ is $C=f(1-.9999\Phi'vv^t)-evv^t$.

Even one subtraction breaks translation invariance, so estimate errors locally using the rms exponent $b$. Let $U_z^2$ sum the mean squares of momenta, magnetic fields and chords at $z$, and $U_+^2$ sum $U_z^2$ within distance 20. Mark $z$ if this neighborhood meets a changed coefficient, with indicator $I_z'$. In the momentum identity, bound the errors in the equations, the terms $(\dot M_i)p_j$ and shift commutators on fields in norm by
\[
 10^{32}[(10^{-b}+\lambda I_z')U_+
       +10^{134}g^2+10^{12}g^2/\sqrt\lambda].
\]
The cube identity leaves at most fifteen chord pairs. Differentiating a face or shift leaves one ordered product bounded by Eq.~\eqref{eq:field-ordered}. Coefficients change by at most $500\lambda$ including repeats. For $Z=T+\sum fU_z^2$, Eq.~\eqref{eq:field-shell} and $\chi^2>.45$ through $s/2$ give $\sum uU_+^2\le10^{14} Z$ on the enlarged support. Since $\sum I_z' U_+^2\le10^{14-2b}$, even with the factor $R$ the marked terms cost at most $10^{46+2w-2(b-S)}\lambda T$. For other errors use $b-S\ge92$, $S\le218.5625$, $N\ge10^{77}$ and $|\nabla C|\le10^3u/N$. The quadratic chord correction gives $Z\le2T+11\sum f A_z$.

Summing by parts with $2\operatorname{Re}\langle M_i Y,D_i Y\rangle=|V_iY|^2-|Y|^2$ gives, for $Y=P,B'$,
$\langle X,C(X+Y)\rangle/2-(\operatorname{tr}C)|Y|^2/2$, with $X_i=V_i^*P_i$ or $V_iB'_i$, respectively. Reindex the shifted squares in the bulk term of $C$ and complete the square in $v\cdot X$ in the cutoff term. The cutoff costs $e|Y|^2/8$ beyond the trace. The magnetic term adds at most $(10/4)\sum_{ij} f|D_iB_j|^2$ since
$\langle V_i B_j,M_i B_j\rangle=(3|V_i B_j|^2+|B_j|^2-|D_i B_j|^2)/4$.

The gradient term is a lattice correction. We bound it by the curl and divergence of $B$. To control the curl use the magnetic force $F=i[H_{\rm mag},Y]$ on a component $Y$ of $p$, retaining all subtractions. Put $v_F=\|F\psi\|$, $u_Y=\|Y\psi\|$. The energy forms on $Y\psi,F\psi$ are at most $21g^2,320g^2$, respectively. The first uses four face Hessians and the matter Hessian. For the second, generator orthogonality bounds each mixed derivative of a normalized trace by one in vector norm, with squared incidence multiplicities summing to at most 64. Since $H+10\lambda$ is positive on adjoints and $\|iHY\psi-F\psi\|\le10^{134}g^2$, Cauchy's inequality gives
\begin{align*}
 v_F^2&\le\sqrt{(21g^2+10\lambda u_Y^2)(320g^2+10\lambda v_F^2)}\\
 &\quad+10\lambda u_Yv_F+10^{134}g^2v_F,
\end{align*}
so $v_F^2\le100g^2+30\lambda u_Y^2$ by $\sqrt{ab}\le2a+b/8$ and absorption. Sum over 72 components and divide the force by ten to bound the backward curl of $B$. In the curl and divergence squares of $\sqrt f B$ mixed differences cancel up to shift commutators. The two product rules multiply the squared source by at most twelve. Since $2G-3S-2w\ge17.75$, summing shells gives $\sum f g^2\le10^{-16}T$. Including derivatives of the weight yields
\begin{align}
 \tfrac12\sum(1-.9999\Phi') f A_z
 &\le .625\sum e A_z+1.33\cdot10^{-8}T\notag\\
 &\quad+1.3\cdot10^{-8}(T+110\sum f A_z).
 \label{eq:field-stress}
\end{align}
Since $A_z$ is at most $2.01$ times the scaled local energy, Eq.~\eqref{eq:field-shell} bounds the cutoff term by $4.1\cdot10^{-6}T$. Use $\Phi'\le1$ to absorb the last term and get $\sum fA_z<.086T$, then $\Phi'=0$ in the core to obtain
\begin{equation}
 \sum_{R\le N} A_z\le .0000087 T .
 \label{eq:field-core}
\end{equation}

\paragraph{From an average to one field.}
At fixed energy a free Maxwell field obeys a Helmholtz equation. In the continuum its value at the center equals a weighted spatial average. We control the corrections to this relation to improve the exponent from $b$ to $v_*$. We argue by contradiction. A large field at one site would require more energy in the ball than Eq.~\eqref{eq:field-core} allows. When the box limits the radius we use the bound on the whole torus instead. Suppose $m\ge\sqrt{.1}\,10^{-v_*}$. Before spectral projection transport $P\psi,B'\psi$ to a site attaining $m$ so they carry the same adjoint charge. Suppressing $\psi$ and writing $d$ for the ordinary exterior difference, put $dP=iHB'+r_1$, $d^*B'=-iHP+r_2$, $d^*P=r_3$, $dB'=r_4$. The remainders include transport derivatives. Eliminating $B'$ gives $(\Delta-H^2)P=iHr_2+d^*r_1+dr_3$ with $\Delta=d^*d+dd^*$. For $B'$ the sign of $iH$ reverses.

We restrict the energy so that the averaging kernel oscillates at most once across a radius. For averaging scale $10^L$ take $a_*=10^{-L}$, $N=\lfloor2.25/a_*\rfloor$ and energy filter $Q_{\rm av}^2=(1-H/(2.59a_*))_+$. At retained energy $E$ put $\theta=EN$, $j(t)=\sin(t)/t$ and $c^{-1}=4\pi\int_0^1t^2j(\theta t)^2dt$. Use the radial kernel $K_E=cN^{-3}j(ER)\mathbf1_{R\le N}$. The continuum Helmholtz potential for $\delta_0-K_E$ is
\[
 \frac{c}{R}\int_{R/N}^1\frac{\sin(\theta(t-R/N))\sin(\theta t)}{\theta^2}\,dt
\]
inside the ball and zero outside, by differentiation. On the lattice, unit cubes and the spectral theorem bound the squared row norm of $Q_{\rm av}K_E$ by $\sup_E Q_{\rm av}(E)^2(c+10^6/N)/N^3$. With $c=\theta^2/[2\pi(1-j(2\theta))]$ the row norm is below $.429a_*N^{-1/2}$. To check, put $t=E/a_*\in[-1,2.59]$ by the adjoint bound. For $|t|\le1/4$ expand $1-j(2\theta)$ through fourth order from below. Else split $t$ at spacing $1/2000$ and bound $j(2\theta)$ above by its degree-40 Taylor polynomial at $4.5t_{\rm mid}$ plus $.001$ using $|j'|\le1/2$ and $2.2499\le a_*N\le2.25$.

The continuum potential is singular at the very site whose field we want. Before sampling on the lattice replace the singular part $1/(4\pi R)$ inside radius $l$ by $(3/l-R^2/l^3)/(8\pi)$. For $l$ and the correction scale $M_c$ use $(10^{16},2^{210})$ for $b<311$, otherwise $(10^{26},2^{260})$. The central source becomes $K_l=3\mathbf1_{R\le l}/(4\pi l^3)$. Applying $\Delta-E^2$ incurs summed absolute error $\le10^{11}/l+10^6 l^3/N$. Inside, the stencil is exact on the quadratic and the regular part is bounded by $7/N$. Between shells Taylor's theorem gives $10^8/R^4$ per site using three derivatives. Matching first derivatives gives $10^8/R^3$ within one step of either boundary.

To recover the field at the origin from $K_l$, apply $1-K_l$ to the telescoping identity
\[
 1=p_{M_c}+\sum_{j<M_c\ {\rm dyadic}}(j^2/12)p_j^2\Delta,
\]
where $p_j=(\sin(jt)/(j\sin t))^2$, $\sin^2t=\Delta/12$, so $p_j-p_{2j}=(j^2/12)p_j^2\Delta$. Integrating $p_j\le\min(1,30/(j|k|)^2)$ over momenta $k$ gives row norms $\|D_i p_j\|_2\le30/j^2$ and $\|(j^2/12)p_j^2 D_i\|_2\le.7/\sqrt j$ for ordinary differences $D_i$. The latter row covers at most $11j^3$ sites. Telescoping the shifts bounds the $p_{M_c}$ remainder by $(120/l+1800l/\sqrt{M_c})m$. At energy cutoff $\Lambda$ the two time derivatives in the curl equations contribute at most $18M_c\Lambda m$.

With paths along axes in order, each source $r_i$ within radius $2N+20$ has norm at most
\begin{align*}
 &10^9N(10^{-b}m+10^{13}g^2/\sqrt\lambda)\\
 &\quad+10^{140}g^2+10^{13}\lambda m\mathbf1_{\rm marked}.
\end{align*}
Summing Eq.~\eqref{eq:field-ordered} over color bounds a chord or momentum times a field by $2\cdot10^{-b}m+10^{12}g^2/\sqrt\lambda$. Telescoping the six faces twice in the cyclic identity leaves chord pairs. Subtracting the linear curl from a face derivative leaves a chord times a momentum. Neighboring paths sweep at most $12N$ faces and differentiating a path meets at most $9N$ links. The first term allows six incidences, 24 tangent directions, both orders, commutator norm five, metric conversion 100 and a factor ten. Reordering or differentiating twice on one link gives $g^2$ times two generator insertions. The current and charge bounds are $10^{134},10^{126}$. Coefficient corrections occur only at marked sites.

After summation by parts each row of source weights has absolute sum $\le10^5 N$ and entries below 12. Indeed the potential and its differences are bounded by $10/\max(l,R)$ and $100/\max(l,R)^2$ before applying $HQ_{\rm av}$ and $Q_{\rm av}$, respectively. Sum over shells and include the dyadic correction. Using the entry bound at $\le50\cdot41^3$ marked sites, all 32 rows contribute $<10^{-6}m$ for the exponents below.

An upper bound on the filtered field is useful only if the filter retains nearly all its norm. For $b<311$ the single-field double commutator bounds the decrease in squared norm by $10^{24+L-2(X-v_*)}m^2$. Thereafter use the smaller double commutator of the transported $K_l$ average. Summed in units of $g^2$ it is below
$10^{12}(10^{-78}+10^{83-2b}+10^{-b}+10^{425}g^2)<10^{-64}$.
Two face derivatives give the squared weight sum $10^{-78}$ with at most 16 neighbors. Differentiating a transporter leaves a chord or momentum. The kinetic commutator leaves two momenta with fewer than $10^{83}$ link directions. Commuting one momentum through the averaged electric derivative gives coefficient sum $\le48(120+5)$ and derivative $\le48(600+25)$. Commuting again costs below $10^9$ by the same product rule. The averaged derivative is symmetric since the generator on its path differentiates its own adjoint action to zero.

Cutting the unaveraged field at energy $10^{-100}$ loses at most $2\cdot10^{-68}+10^{6+100-2(X-v_*)}$ in relative square by the adjoint lower bound and four incident terms. Compare with the average at this cutoff, apply $Q_{\rm av}^2\ge1-H/(2.59a_*)$ to the average, then undo the averaging after filtering. Both comparisons use the dyadic correction. On the adjoint sector $\|Q_{\rm av}\|<1.2$ and $\|HQ_{\rm av}\|\le4a_*$. All losses including the quadratic chord correction total at most $.002m$. Hence
\[
 .998m\le .429a_*N^{-1/2}\Big(\sum_{R\le N} A_z\Big)^{1/2}.
\]

Each improvement of the rms exponent allows a larger averaging radius until we reach the volume limit at the next step, since the nonlinear errors contain a second field. At each step use the previous bound for the current list and every one-term extension. An arrow gives the new exponent $v_*$. Set $S=\min(b-92,211)$ unless specified otherwise.
\begin{itemize}
\item Equation~\eqref{eq:field-shell} gives $b=87$. For four shorter steps through $134,169,196,212$ at $L=(b-24)/2$ use only the dyadic identity, taking $N=M_c$ the largest power of two below $10^L$. Project through $\Lambda=10^{-L-6}$. Time derivatives cost $18\cdot10^{-6}m$. Since $Y\psi$ carries adjoint charge, we use $H+1.5\lambda\ge0$ in that sector by Eq.~\eqref{eq:unrestricted-charge}, giving
\[
 \|\mathbf1_{H>\Lambda}Y\psi\|^2
 \le \frac{\langle[Y,[H,Y]]\rangle/2+
                 1.5\lambda\|Y\psi\|^2}{\Lambda+1.5\lambda}.
\]
The same source estimate applies. Since $\|p_N\|_2\le3.4N^{-3/2}$ by radial integration, Eq.~\eqref{eq:field-shell} and $v_*\le w+1.5L$ bound the final average by $.06m$.
\item For $y\ge200$ take ten steps $b\to b+10$ at $L=(b-58)/2$ using Eq.~\eqref{eq:field-core}. We weaken the resulting exponent $312$ to $311$ to treat both volume ranges together.
\item For $y<200$ use the whole-torus bound instead, $212\to250\to278\to300\to311$ at $L=\min((b-26)/2,\lfloor y\rfloor-41)$.
\item Take $311\to332\to344\to350\to352\to356$ at $L=\min(\lfloor(b-26)/2\rfloor,y-41)$. Use the whole-torus bound if the volume limits $L$, otherwise Eq.~\eqref{eq:field-core}.
\item Finally use the same rule at $L=\min(165,y-38)$, $S=218.5625$, $v_*=363.75$.
\end{itemize}
With Eq.~\eqref{eq:field-core} the average divided by $\sqrt{.1}\,10^{-v_*}$ is at most $.429\sqrt{.000087}\,1.001\cdot10^{v_*-w-.49995(S-L)-1.5L}<.66$. With the whole-torus bound the squared ratio is at most $.429^2\cdot10\cdot2.01\cdot18410\cdot10^{3(y-L)-2(X-v_*)}/2.2499<.64$. Both contradict the assumed $m$, giving rms exponents $v_*,v_*+.65$ for $|p_e|,q_p$ since $1/\sqrt{20}<10^{-.65}$.

\paragraph{Physical superpositions.}
To pass from ground states to the entire band, take $m_s=30$ identical subtractions at one $F$. With $4+10+5+1$ extensions this uses at most fifty entries. The rms bound is $u=10^{-363.75}$ for $|p_e|$, $10^{-364.4}$ for $q_p$. Testing the original Hamiltonian on the modified minimizer gives $K=g^2(H_0-E_0)\ge m_s\lambda(F^2-u^2)$ on physical states.

The quadratic bound controls the second moment. To obtain high moments we apply it to a state weighted exponentially at large $F$. Put $\eta=2\cdot10^{-27}$, $\varepsilon=10^{-8}$ and $u_*^2=u^2+(D+10^8\eta^2)g^2/(m_s\lambda)$. Maximize $R=\|w\psi\|$ over unit band vectors with $w=\min(C,\exp[\eta(F-(1+\varepsilon)u_*)_+/g])$, $C\ge1$. Band invariance under $K$ gives $\operatorname{Re}\langle w\psi,wK\psi\rangle\le Dg^2R^2$.

For the maximizing vector, $\langle w\psi,K w\psi\rangle$ differs from $\operatorname{Re}\langle w\psi,w K\psi\rangle$ by $\langle\psi,[w,[K,w]]\psi\rangle/2$. This difference costs at most $10^8\eta^2g^2R^2$. For chords differentiate $w$ in 96 directions. For electric length use intervals of width $2\sigma g^2$ separately for faces and matter. They shift the length by at most $\sigma g^2$ with $\sigma=5,10^{290}$, respectively, leaving three block diagonals. Subtract the common infimum on each block pair from both weights. Each difference is at most $10\sigma g\eta$ times that infimum, and the local norms in $K$ give $6000(160\cdot25+10^{170+580}g^2)<10^8$.

Hence $\|Fw\psi\|\le u_*R$. The weighted fraction above $(1+\varepsilon)u_*$ is at least $1-R^{-2}$, so $R\le2/\sqrt\varepsilon$. Remove the cap by monotone convergence. Since $\eta u_*/g\ge J$, $F^j/w$ decreases above $(1+2\varepsilon)u_*$. The relative tail is below $2e^{-\varepsilon J}/\sqrt\varepsilon<\varepsilon$. Thus $(1+4\varepsilon)u_*<3.574\times10^{-363}<f$ proves Eq.~\eqref{eq:band-rough}. In particular a measurement of $F$ above $t>f$ has probability at most $(f/t)^{2J}$ in any normalized physical band state.
\subsection{From local energy estimates to an exact subspace}\label{sec:patch-e}

We show that a single rotation takes the entire physical band through $.995\gamma$ into $\mathcal Y$ with the bounds on local observables of Sec.~\ref{sec:patch-a}. This removes the virtual pairs that would otherwise register as mirror excitations. Write $\Pi=\Pi_{\le.995\gamma}$ and $y=\log_{10} n$. For $y<174$ we bound the angle between the low-energy space and $\mathcal Y$ directly. At larger volumes, small errors at many sites can make this angle large even in the vacuum. We then test for excitations locally and rotate away the failures simultaneously.

\paragraph{Direct comparison for $y<174$.}
We first compare the matter at fixed links to matter at a flat connection. We then use the electric and magnetic energies to bound the probability of fields for which the comparison fails. Write $\nu_i=10^i$, $V=n^3$ and $\mathcal V(r)=(2r+1)^3$. Take $\xi=x$ on the eleven lattices of Sec.~\ref{sec:compact-b} and $\xi=g_0$ for the fixed-coupling bound. Compare $q^2=\sum_p q_p^2$ to $s^2=Vu^2$ with $u$ chosen by volume. Write $B$ for matter above its identity-link minimum, $V_{\rm mag}$ for the plaquette potential. Subtract $Z/n$ from gauge energy.

\paragraph{Commuting periods.}
The flat gap requires commuting holonomies. For $q\le s$ we approximate them as follows. Averaging selects coordinate planes through one origin with total squared tangential curvature $\le s^2/n$. Swapping periods sweeps $n^2$ faces, costing $\sqrt n s$. Cut at largest spectral gaps, keeping central factors on seams. The log divided difference $\le(4\pi/5)/\sin(\pi/5)$ gives $\|[A_i,A_j]\|_{\rm F}\le K$ for Hermitian period logs $A_i$ with $K=18.5\sqrt n s$. Distribute $A_i/n$ along each axis in coordinate order. Appending a link sweeps at most three length-$n$ strips and two $n^2$ seam rectangles. Moving increments costs $3K/n$ inside and $6K$ on seams, so residual logs have maximum, sum and Euclidean norm below $\nu_4ns,\nu_5n^{7/2}s,\nu_5n^2s$.

Minimize $\|A-D\|^2=\sum_i\|A_i-D_i\|_{\rm F}^2$ over commuting triples, preserving subgroup blocks. Split the first spectrum at gaps exceeding $h\sqrt K$, then the second per cluster at $l\sqrt K$. Diagonalizing the third gives
$\|A-D\|^2/K\le10(h^2+l^2)+2/h^2+(1+2/h^2)^2/l^2<31$
for $h^2=1.2,l^2=.85$. Five levels at unit spacing give squared spread ten. Block projection adds twice the product of discarded norms to the commutator bound.

A single flat field leaves an error linear in the change of periods. Instead we average over flat fields, matching the original logarithms in the mean. We shall also need the opposite shift for an upper bound. In the minimizing basis $D_i=\operatorname{diag}A_i$. Let $d,r$ be the triples of diagonal differences and off-diagonal entries per unordered color pair. Stationarity gives $d\cdot r=0$, hence $\sum|d|^2|r|^2\le3(32K)^2/2$ by commutator minors. On disjoint events for $r_i\ne0$, each of probability $p=\min(p_0,|r_i|/|d|)$ ($p_0$ if $d=0$), merge both diagonals at their midpoint in all directions and insert $\pm r_i/p$ and conjugate only along $i$. With probability $b$ subtract the mean diagonal drift divided by $b$ from $D$, else keep $D$. The commuting triple $T$ satisfies
\begin{align}
 {\mathbb E}(T-D)&=\pm(A-D),\quad {\mathbb P}(D)\ge1-30p_0-b,\nonumber\\
 {\mathbb E}\|T-D\|^2/K&\le31/p_0+430+107.5(1+30p_0/b)
 \label{eq:short-centering}
\end{align}
by $\sum_i\sum|d||r_i|\le215K$ and Cauchy--Schwarz on the correction.

\paragraph{Matter on the shorter tori.}
For $y<61$ take $u=50\xi$ on the sequence and $100\xi$ otherwise. Compare the matter Hamiltonian to $H_D$ at the flat connection determined by $D$. Varying a parallel transport inserts a charge at a step along its path. To keep the cost small we use the energy of the state to bound these insertions. Let $E_D=\min H_D$, $z_D=\langle H_D-E_D\rangle$. The component $\eta$ off the complementary vacuum (full vacuum after joining) satisfies $\|\eta\|^2\le\nu_{45}z_D$. For charge $G_j$ inserted at a translated path step, averaging over symmetries gives
\begin{equation}
 \int\sum_j\|G_j\eta\|^2
 \le\nu_{41}V\|\eta\|^2+2\nu_{84}q_b^2z_D .
 \label{eq:short-arrays}
\end{equation}
Here we exclude centers within $5\nu_{26}$ of inactive sites. To see the estimate, undo the ordinary rotation in the orientation being integrated. The register terms in the positive windows of Sec.~\ref{sec:patch-b} sum to the nonconstant register count in this frame, averaged over orientations. The transfer before pin compression costs at most $512(2+n/b')^3 E<2\nu_{-75}$ up to a scalar, with $b',E$ as there. For the inactive penalty below we sharpen this to $2\nu_{-123}$. On the side-$\nu_{62}$ torus restrict the summed difference to the union of $\nu_{48}$ translates of one transfer box at spacing $\nu_{46}$. No string reaches two boxes. The restrictions are identical up to seam signs by period two, so their spectral widths add. Thus the norm on one box modulo scalars is at most $E/\nu_{48}$ before taking the six outer-layer differences, which remove the scalar. Centering and using $\|\eta\|^2\le\nu_{45}z_D$ leaves a count below $2z_D/\delta$. Use the protected flat hopping for this estimate. For unjoined states store the free occupations and fill the joined free modes. The transfer holds on the full register space. The masks of Sec.~\ref{sec:matter-d} preserve the inactive flags, and an inactive register always fails its test.

Away from the excluded centers the masks on the restricted charge test are all one since $r_H+r_*<5\nu_{26}$. Each failed register test affects at most $(2\cdot1166\nu_9+1)^3$ nearby charges by Eq.~\eqref{eq:ang-radius}. Even the bare bound $7q_b$ there costs less than $\nu_{40}q_b^2$ per failed test, allowing a factor $1.1$ on squaring. Elsewhere use Eq.~\eqref{eq:ang-charge} on local constant inputs. Inserting a normalized local term (core) at $D$ or its adjoint in the same orientation replaces $2\nu_{84}$ by $\nu_{97}$. Indeed the unrotated density preserves the register tests and restoring the normalized core costs $<\nu_{-278}$ by Eqs.~\eqref{eq:mat-delete},~\eqref{eq:mat-attenuation} and~\eqref{eq:prop-halo}. Excluded centers cost $4q_b$ with multiplicity at most $(10\nu_{26}+1)^3< I/1000$ per inactive register, where $I=1.01\nu_{84}$.

Use $(p_0,b)=(21\nu_{-6},7\nu_{-5})$ in the active sector ($I=0$), $(.0115,.125)$ otherwise. Subtract the mean comparison using the plus sign in Eq.~\eqref{eq:short-centering}. Period derivatives at $D$ cancel. Mean squared link speeds sum to $(\mathbb E\|T-D\|^2+62K)/n^2+2(\nu_4ns)^2\le h$, $h=2.75\nu_9\xi,6.65\nu_6\xi$, respectively. The loss on $\eta$ divided by $z_D$ is at most
$\nu_{10}n^2s(\nu_{66}\sqrt V+64\nu_{63}q_b)+2\nu_{65}n^{7/2}s+8\nu_{53}q_b I ns+3.2\nu_{39}q_b^2h(\nu_{103}+4\nu_{43}I)$.
Use Cauchy on translated charges, the sum on hopping and maximum on excluded centers. Expanding from both ends leaves unitaries between generators and both arrays at $D$. The factor $6(8\cdot.081)^2\,4/a_c$, $a_c=236001\delta$, gives fractional losses below $.0002,.02$. Terms touching the vacuum including hopping tails cost $\nu_{31}n^{7/2}s+\nu_{105}Vh+\nu_{52}Vs+\nu_{-220}$. Retain weight $.9993$ on active inputs at $D$. Equation~\eqref{eq:flat-minimum} gives, with $d=\nu_{-100}$ on the sequence and $\nu_{-75}$ otherwise,
$B+V_{\rm mag}\ge q^2/(2\xi^2)-d$
and, in the active sector at $q\le s$, $B+d\ge.9991(H_D-E_D)$.
Each flat costs $\delta-\nu_{-110}$ per inactive register. The average excitation energy includes $z_D$ with weight at least $.53$. We can therefore deduct $.02z_D$ from this part and still keep the inactive penalty from the full average. In particular the lower bound is $.98(\delta-\nu_{-110})-d$. For $s<q\le S=2\nu_{16}\sqrt V\xi$ bare charges cost $\nu_{133}nS+\nu_{337}\xi+\nu_{52}S+\nu_{-220}$ per site. Half the magnetic energy covers this and, beyond $S$, the full bound $\nu_{25}V$.

Bound the second joined eigenvalue below on the flat vacuum complement, the first above on the vacuum. Diagonal color symmetry kills the off-diagonal first variation. The moments below give join error $<\nu_{-7}\gamma$ using $V\xi,n^{7/2}s$ on quadratic and residual terms, hence gap $>.9987\gamma$ by Eq.~\eqref{eq:band-sharp}.

\paragraph{Physical trial at fixed coupling.}
For fixed $g_0$ we need a physical trial state whose energy reproduces the gauge zero-point subtraction. We use the oscillator vacuum for nonconstant transverse modes and a broad packet for the constant modes. This bounds the subtracted physical minimum above by $\nu_{-70}$ through $y=174$. Write $U_{zw}=k_z\exp(i\sqrt{e_5}(H+T)_{zw})k_w^{-1}$ for rotations $k$, constant $H$ and mean-zero transverse $T$. Use the oscillator Gaussian tapered in $\max|T|$ between $\nu_6,2\nu_6$, the tent $(1-\|H\|/\nu_{44})_+$ in all-link norm and the identity-link singlet rotated by $k$, dividing by the square root of the Haar Jacobian. Constant rotations cancel. For log maximum $a_*=\nu_8\xi$ two representatives differ by a rotation within $100na_*$ of a constant. Its centered log $w$ changes links by $\nabla w$ up to $\nu_9na_*\|\nabla w\|$ by Poincar\'e. Transversality gives uniqueness.

Off constants use orbit coordinates $R=(-\Delta)^{-1/2}$ of row norm $<10$ by cubic shells. The unscaled differential $J=(J_h,J_v)$ in field and orbit directions departs from orthogonality by $\nu_5na_*$ in norm and $\nu_6\sqrt V a_*$ in Hilbert--Schmidt norm. Subtracting the zero-field trace in $\operatorname{tr}J^{-1}\partial J$ bounds the scaled gradient by $\nu_{14}\sqrt{Ve_5}a_*$. Averaging exponential derivatives bounds the Schur complement loss by $\nu_3a_*^2+2C^\dagger C$, $C=J_v^\dagger J_h$. At first order $R$ acts on incoming commutators of log and Gaussian gradient. For each output color the squared structure constants sum to 50. In the direct Wick contraction use covariance norm $<2$ for the gradient, leaving only the same-link variance of $T$. Cauchy--Schwarz gives the same bound for the exchange contraction. By Wick, the row bound and link variance $\le100$ give variance below $\nu_{11}V\xi^2$. Other terms of $C$ cost $5a_*+\nu_6na_*^2$. Tent and cutoff cost $<\nu_{-83}$. Cubic magnetic terms vanish by symmetry, leaving errors below $\nu_{40}V\xi^2+\nu_{56}n^2V\xi^4$.

A charge smeared with a unit $\ell^2$ array on the singlet has squared norm below $\nu_{235}$. Sum free filled-to-empty squares and divide the complementary double commutator by twice the gap. Use $\nu_{24}$ for a charge on the singlet, $\nu_{128}$ otherwise, with $(2r+1)^6$ translates by Cauchy at strengths $\nu_{-33},\nu_{-450}$ for $r=24\nu_9+11,r_H$. Orbit energy is below $\nu_{240}V\xi^2$ without real cross term. Matter first variation vanishes. Expand each product of transports from both ends, leaving unitaries between the insertions. At least one charge then acts directly on the singlet. Two insertions cost $\nu_{225}V\xi^2$ using $[3r(2r+1)^3]^2$.

\paragraph{Curvature at long wavelengths.}
On larger tori the same plaquette energy can correspond to a much larger link displacement. Inverting the curl costs an inverse momentum. We therefore measure the slowly varying part of the curvature on successively larger boxes, and reserve magnetic energy for it below. Split $61\le y<174$ at $104,130$ with $u/\xi=\nu_7,\nu_4,200$, respectively. In boxes of sides $d_j$ to $2d_j$ transport chords $Y'=U_p-I$ to the lower corner along coordinate paths. Project orthogonally onto polynomials of degree $\le600$ per axis by component and orientation, then undo transport. Average over translated partitions to get $P_j$. Define $Q_j^2=\langle Y',P_jY'\rangle$, $H_j=Q_j/(\sqrt V\,10^{t_j}\xi)$, $H=\max(1,\max H_j)$ and $z=10^{t_k}H\xi$ at the last scale $k$.

Label each resolution by $j$, corresponding to momenta through $10^{-j}$. The box size $d_j$ and the scale $10^{t_j}\xi$ in $H_j$ are chosen together. Start with $4,5,7,10,14,20,29,42$ and insert the following labels in increasing order, omitting duplicates. For $y<104$ add $k=\lfloor y\rfloor-2$, $j_0=1+\lceil(2k+2)/3\rceil$ and $62$ if below $j_0$. The pairs $(\log_{10}d_j,t_j+1.5j)$ are $(j+1,16)$ except $(k-2,32.5)$ at $k$. For $y\ge104$ add $62,80,90,k=\lfloor y\rfloor-10$, also 112 if $k>112$ and 135 if $k>151$. Use $(j+1,12)$ through 42 and $(j-2,19)$ thereafter.

\paragraph{Recovering the links.}
We now bound the displacement of the links from the flat field $F_0$ of $D$. We first choose a gauge in which the nonlinear terms in the curl can be absorbed, then use the bounds at each momentum scale. Use rms $|\cdot|_2$ and unnormalized $\ell^p$. Separate the constant shift ($\le\nu_4\sqrt u$) from $F_0$. The residual log $A$ satisfies
$M(A)=\sup_{w,Q}w^{-2}\sum_Q|A|\le\nu_7n^2u$
over cubes $Q$ of side $w$ per component. Ordered strips count each face at most $w$ times, or $w^2$ on a selected plane. Across seams the transported period has planar gradient of squared sum $\le82ns^2$ by the strips and transverse transports. Reflect to a $2n$ torus and apply Fourier Cauchy to point differences with $\sum_{l\le n}8/l$.

Off constants let $G,K'$ invert covariant gradient and curl at $F_0$ by adjoint over Laplacian. Shifts are $\le5.04/n$ per axis. Both cost $\nu_6$ from $M$ to maximum and $300n$ on maximum, gradient projection $\nu_5$ on $M$. Indeed through heat time $n^2$ a Poisson walk difference costs $\min(2,t^{-1/2})$ by variance. Summing kernel maxima on cubes of side $\lceil\sqrt t\rceil$ by total variation gives $32/\sqrt t$ from $M$ to maximum for $t>1$. Apply differences at half times, then sum shells $[l,2l)/n$ with $\le675l^3$ labels and weight $e^{-l^2}$.

To remove gradients rotate sites by $-GE$ for each remainder $E$, initially $A$. Log composition contracts in $M$ by $100[\nu_{13}n^2u(\nu_6+\nu_5)+2\nu_9n\sqrt u]<.001$. The nonconstant log solves $W=K'(Y_a-TW)$ with skew traceless curvature $Y_a$ and integrated nonlinear curl derivative $T$ bounded by $\nu_5$ times neighboring displacements. Absorption using $M$ gives $|W|_\infty\le110\sqrt V u$. Interpolating shell bounds $n/l,26\sqrt{l/n}$ into $\ell^2,\ell^\infty$ gives $100n^{1/4}$ from $\ell^2$ to $\ell^4$ for $K'$ and its adjoint. H\"older gives contraction on $\|W\|_4\le200n^{1/4}\sqrt V u$ and $\|K'T\|_{2\to2}<\nu_{-19}$. Uniqueness uses $M(W)\le n^{1/4}\|W\|_4$.

In this gauge write $U=\exp(C+W)F_0$ with $C$ constant and $W$ of mean zero. Use the constant links $R=\exp(C)F_0$ for transport along each coordinate segment. The product is ordered, so the links in different directions need not commute. For $P_j$ test shifted frequencies $\le10^{-j}$ at unit rms, hence maximum $\le25D_j$, $D_j=(n10^{-j})^{3/2}$. Constant transport gives arguments $\le21$, Taylor error $\le e^{21}21^{601}/601!$ per axis. By duality path length $\le6d_j$ and average load $\le18d_j$ bound rms curvature on this ball by $\min(u,1.001H10^{t_j}\xi)+\nu_3d_jD_j u|W|_2$. Curl inversion to the next label $l$ costs $10^l$, ending at $y$. Sum squares including $(\nu_4u)^2$ and absorb transport (coefficient $<\nu_{-18}$). For $A'=\log(U R^\dagger)$ the term linear in $W$ has constant coefficients and hence zero mean. Absorbing the mean into the constant links twice leaves $|A'|_2\le\min(100nu,10^a H\xi)$, $|A'|_\infty\le\nu_3\sqrt V u$ for the residual log $A'$, with $a=17$ below 104 and 13 thereafter.

Since the centered linear term averages to zero, $|A'|_2^2,\nu_{-4}|\overline{A'}|\le L$. Use $L=\nu_{19}nuH\xi$ below 104 and $L=\nu_4 H\xi\max(\nu_8 u^2/\xi,\max_{j\to l}10^{2l+t_j}u)$ thereafter, bounding squared minima by products. Write the refitted constant links as $\exp(i A_i/n)$ apart from central seam factors, reusing $A$ for the new period logs. Fit commuting logs $D$ as above and call the corresponding flat links $F$. Repeat the Fourier tests with frequencies shifted by the adjoint action of $F$, keeping $A'$ relative to the actual constant links. This gives constant plaquette chord $\le2z$ and nonconstant curl $\le1.03H10^{t_j}\xi$ on each ball. Indeed $L/z<\nu_{-46}$. Transport error plus $\nu_7D_j L+\nu_{15}\sqrt{zL}$ for quadratic and changed constant terms is $<.023H10^{t_j}\xi$ at both endpoints for each list (affine log bounds). The constant logs give $K=3n^2z$, hence displacement $\le20\sqrt z$.

\paragraph{Retaining magnetic energy.}
We need the gauge zero-point energy and a penalty for large or slowly varying curvature. Completing the square with the flat polar factor reproduces the zero-point term at flat links. Reducing this factor in selected directions leaves part of the magnetic energy to pay for curvature. For fixed $g_0$ and a real link-to-face contraction $C$ put $Y=(U_p-I)/\sqrt5$, $J=\partial Y$ in invariant directions and $\mathcal D=\sqrt{e_5/2}\,\partial+C^*Y/\sqrt{2e_5}$. The unsubtracted gauge form is
$\mathcal D^*\mathcal D+(\|Y\|^2-\|C^*Y\|^2)/(2e_5)+\operatorname{div}(C^*Y)/2$.
Use the radial partition of Sec.~\ref{sec:patch-d} at $s$, $C=0$ outside. Pairing $J$ with the polar factor $P_F$ of the flat Jacobian loses $\le\nu_{58}Vz$. First order sees only mean diagonal terms and second order costs $\le\nu_{10}V(93z+L)$. Below 61 use $\nu_5 n\|A-D\|^2+\nu_9n^4s$.

For $y<104$ freeze the polar factor $P$ on the leading $48V$ singular directions in each sine-cosine cell of width $\sqrt\xi$. For perturbation $p=\nu_7\sqrt\xi$ from flat the loss is $\le\nu_8Vp^2+\nu_6p$. In flat singular bases $S=\sum\omega_i(1-P_{ii})$ bounds squared row and column errors weighted by $\omega_i/2$. Optimize $p\|P-P_F\|_1-S$ by Cauchy with $\sum_{\omega_i\ge1/n}1/\omega_i<\nu_6V$ and remaining trace norm $\le2\nu_5+nS$ by rank. Localization costs $\nu_{12}V\xi$. For $y<61$, $C=P$ gives loss $<.00049\gamma$ including trial. On the sequence use Eqs.~\eqref{eq:short-unprojected} and~\eqref{eq:band-pregauss}. Both exclude inactive registers.

For $y\ge104$ avoid freezing by taking for $P$ the link-to-face block of $\operatorname{erf}(B_U/t)$ on the symmetric dilation $B_U=\left(\begin{smallmatrix}0&J\\J^*&0\end{smallmatrix}\right)$ on faces and links, $t=\nu_{-17}n^{-3/4}$. Since $\|B_U-B_F\|<t$, at most $48(1+101nt/2)^3$ leading singular values lie below $100t$, costing $\nu_9Vt^4+\nu_{-3000}$. On link axes $e_i$ set $T_U(A)=\sum_i(\partial_i B_U)Ae_i$. The sine integral gives the divergence of $P$ as the real face part of $\frac2\pi\int_{a,b>0}w(a+b)e^{iaB_U}T_U(e^{ibB_U})\,da\,db,$
$w(c)=e^{-c^2t^2/4}/c$. Four incidences give $\|T_U(A)\|\le\nu_4\|A\|_{\rm HS}$, $\|(T_U-T_F)(A)\|\le\nu_6\sqrt V L_0\|A\|$ with $L_0=2\nu_{11}\sqrt z$. At $F$ color and conjugation symmetry give a scalar inner vector on faces since Taylor degree $\lceil\nu_6/t\rceil$ through time $100/t$ fits a contractible box. Replace scalars by multiples of $U_p$ killed by $J^*$, costing $\nu_6\sqrt V u$, and use $\operatorname{Re}\operatorname{tr}(U_p-I)=-q_p^2/2$.

To estimate the change of the inner exponential, let $I_l,I_f$ inject links and faces. Split the link identity into $P_s+P_T+P_L$ at $F$, with $P_s$ the frequencies $\omega<1/n$ and $P_T,P_L$ the transverse and longitudinal projections above this cutoff. For $P_s,P_T$ use
\[
 \begin{gathered}
 (e^{ibB_U}-e^{ibB_F})I_l P_*
 \\
 {}=i\int_0^b e^{i(b-v)B_U}(B_U-B_F)e^{ivB_F}I_lP_*\,dv .
 \end{gathered}
\]
The low frequencies have bounded count. For $P_T$ integrate the flat exponential once by parts after setting $b=c+v$. The boundary and integrated kernel derivative cost $2w(a+c)$, and the inverse frequency row norm is $\le100$. Replace the longitudinal isometry $d_FR$ by $d_UR$ with covariant gradient and inverse frequency $R$ above cutoff, costing $\nu_4\sqrt V L_0$ in Hilbert--Schmidt norm. By $\int\!\int w=\sqrt\pi/t$ these changes after pairing cost $(2\nu_9VuL_0+2\nu_6Vu^2+\nu_{-930}Vu)/t$. Since $P_L=(d_FR)(d_FR)^*$, the remaining term inside $T_U$ is
\[
 \begin{gathered}
 i\int_0^b e^{iv B_U}I_f Q(Y)(d_FR)^*\,dv,\\
 (Q(Y)h)_p=(Jd_U R h)_p=[(Rh)_{\mathrm{base}(p)},Y_p]
 \end{gathered}
\]
by gauge covariance. This costs $\nu_{11}Vu^2/t^2$ by $\|Q(Y)\|_{\rm HS}\le\nu_4\sqrt V u$ and $\int\!\int(a+b)w(a+b)=2/t^2$.

For $y\ge130$ sharpen the last bound by replacing $B_U,T_U$ in the inner and outer evolutions and the contraction by $B_F,T_F$ at cost $\nu_{15}\ell Vu^2/t^3$ by Duhamel for maximum log displacement $\ell$. On $I_f Q(Y)$ use the spectral projections of $|B_F|$ onto $[1/n,\infty)$, $(0,1/n)$ and the kernel. Integrate the exponential in $v$ on the first and use length $b$ on the second. Cauchy on squared inverse frequencies gives $\nu_{14}Vu^2(\sqrt n/t+n^{-1/2}/t^2)$ (convolution $\le40n^4/V$, small output $27n^2/V$). After $T_F$ the kernel term lies on links and preserves shifted frequencies. Indeed the map from $Y$ to this link vector commutes with translations and conjugation by flat transports, since $T_F$ contracts the rotated input and derivative axes together. The outer kernel on links drops out on projecting to faces. In $Y=J_FA'+E$ the curl cancels the inverse from integrating the outer exponential, with $\|E\|/\sqrt V\le4z+\nu_{-150}|A'|_2$. This costs $VuH\xi(\nu_{23}/t+\nu_{-117}/t^2)$. Set $B_7^2=\sum_{q_p\ge\nu_7\xi}(q_p/\xi)^2$. Applying $(1+K'T)^{-1}K'$ in maximum and $\ell^2$ gives $\ell\le\nu_{11}\sqrt z+\nu_{12}n\xi+\nu_5n\xi B_7$. Total divergence loss fits $\nu_{-54}H+\nu_{-90}B_7^2$.

For $61\le y<174$ penalize large chords and long waves by $C=(1-Z_{\rm f}-\sum_j\lambda_jP_j/14)P$, $(Z_{\rm f})_p=r^{1000}/[8(1+r^{1000})]$, $r=q_p/(\nu_7\xi)$, $\lambda_j=184\nu_{-37-2t_j} f(H_j)/V$.
Raise $f$ from one to $10^b$ by $3w^2-2w^3$ for $w=H_j10^{-a}-1$ between zero and one, with $(a,b)=(15,20),(45,80),(48,88)$. After subtraction we retain $\frac{184\nu_{-43}}{28}\sum H_j^2+.001B_7^2+
 (\mathcal B{\bf1}_{H\ge2\cdot10^a}-D_g)H^2$
for $\mathcal B=\nu_{-23},\nu_{35},\nu_{44}$ and $D_g=2(\nu_{-59},\nu_{-51},\nu_{-51})$.
The magnetic remainder covers $\lambda_jQ_j^2/(14\xi^2)$ and face penalties. Face derivatives and trace cost $\nu_9\sum_p (Z_{\rm f})_p$, negligible below $\nu_6\xi$ and covered twice above. Rank $\le150\cdot601^3 V/d_j^3$ gives trace loss before averaging $\le1.21$ times $\nu_{-59},\nu_{-51},\nu_{-51}$ plus $1.21\nu_{-59}H^2$. Cauchy on paths bounds projection derivatives by $144\sqrt{d_j}$ and tapered $Q_j$ derivatives by 28. Coefficient differentiation costs $\le112\max_j\sup_{H_j}\lambda_j$. The transport commutator uses rank and $Q_j$ on opposite sides, costing $\lambda_j(\nu_{10}Vu/d_j+\nu_4\sqrt{Vd_j}Q_j)$. Transport preserves scalar face arrays.

\paragraph{Comparing matter for $61\le y<174$.}
The flat field used in the comparison can have nontrivial periods. First we bound the dependence of the vacuum energy on these twists. Under twists the joined minimum shifts by $<\nu_{-88}$ and the unjoined drops by at most this. Through $y=150$ use the uniform density estimate~\eqref{eq:flat-density}. The prepared densities agree in a common flat frame up to their spatial tails. Summing the errors only after this comparison gives $(8\nu_{-555}+\nu_{-800})V$ in lattice units, including the remainder on restoring the free sea. Later evaluate each joined and first-copy term in the joined vacuum, moving twists half a period away. Its uniqueness fixes flags. Keep the full local densities and truncate the long Fourier tails at diameter $\nu_{47}$ with error $\nu_{-3000}$. Fourier summation and six cores of radius $2\nu_9$ give $\sup_i\sum_{X\ni i}|X|\|h_X\|\le\nu_{32}$ and twist current norm $<\nu_{800}$. In ground-state response replace $1/\omega$ by $(1-e^{-\omega^2T^2/2})/\omega$, $T=\nu_{49}$, using Eq.~\eqref{eq:band-sharp}. Fourier inversion gives a current commutator with kernel bounded by $\operatorname{erfc}(|t|/(\sqrt2T))$. Through $|t|=\nu_{52}$ intersecting supports give factor $2V\exp(6\nu_{32}|t|-n/(3\nu_{47}))$ weighting steps by $e$. Summed responses are below $\nu_{-900}$. Restore the first-copy sea by Eq.~\eqref{eq:spin-sea}.

Let $a_F$ denote excitation energy at $F$, $W_F=\sqrt{a_F}+\nu_{-275}\sqrt V$. Store free occupations and fill joined free and reflected exterior factors, preserving angular terms without raising excitation. For translated insertion $i$ let $u_i$ be the norm on states with pin defects in its side-$\nu_{29}$ cube after undoing preparation. The reverse count of Sec.~\ref{sec:patch-c} gives $\sum u_i^2\le\nu_{134}(a_F+1.1\nu_{-553}V)$. Against $.9\gamma/1.6^3-\nu_{-85}$ per normalized count use Eq.~\eqref{eq:pin-col-pre} on bra and ket, Young's inequality with $144\nu_{43}$ and 27 translates. Covering gives $\nu_{163},\nu_{229}$ at radii $\nu_{37},\nu_{60}$. On defect-free ends use $b=2\nu_{12}$ per generator, $4b$ after a normalized core or adjoint. Restrict charge divided by $7q_b$ and core separately to radius $3\nu_{28}$, retaining flags through $\nu_{35}$ for scalar compressions. The local return of Sec.~\ref{sec:matter-f} costs $\nu_{-500}$ before taking the bra.

Expand in $A'$ and the refitted period increments $A-D$, never differentiating the fit. Subtract flat comparisons with mean shift $A-D$ for a lower bound. Add the opposite on the flat vacuum for an upper bound. Below 104 the linear residual costs $(cV+\nu_{197}\sqrt V W_F)|A'|_2$, $c=\nu_{19},\nu_{26}$ without and with join by Cauchy--Schwarz over translations, weight $.081$ per core and axial Hilbert--Schmidt coefficient $\nu_{15}$. Parseval with third and fourth derivatives $\le4\nu_7,2\nu_{13}$ gives $Q_0$ moments $\nu_{10},\nu_{16}$. Polar expansion costs factors 18 on derivatives and 280 on pairs. Telescoping the join switch with moments $\nu_8,\nu_{18}$ gives second trace coefficient $\nu_{57}$ per summed squared speed.

\paragraph{Long wavelength variations.}
We cancel the first variation by averaging Hamiltonians with known spectra. Changes of periods supply the constant displacement and gauge transformations supply gradients. To generate transverse changes as well we shall use the noncommutativity of gauge rotations. Use $p=\min(1/60,2|r_i|/|d|)$ and correction probability $1/4$ for periods. At $y\ge104$ also cancel long waves. On nonconstant Fourier labels write
\[
 \begin{gathered}
 A'=\overline{A'}+d_F\lambda+P_k h_T+(1-P_k)h_T,\\
 \lambda=(d_F^*d_F)^{-1}d_F^*(A'-\overline{A'}).
 \end{gathered}
\]
Here $d_F$ on sites subtracts the transported endpoint value from the initial value, $d_F^*h_T=0$, and $P_k$ selects nonconstant modes of shifted frequency $\le10^{-k}$. The bar denotes ordinary mean. Halve nontrivial probabilities and double off-diagonal insertions, preserving mean at squared cost $<4\nu_4z$. Keep $1/4$ at $F$. Use $1/8$ for a gauge rotation by $\pm8\lambda$ with $d_F\lambda$ the gradient part of $A'$ and $1/8$ for $\overline{A'}+P_k h_T$.

Gauge commutators generate the transverse variation. On dyadic shells $w$ of lower frequency $l$ down to $1/n$ (include constants last), curl and Parseval give $\sum l^2|w|_2^2,\sum|d_Fw|_2^2\le4z^2$. Use $8^3$ product tents of width $n/4$ spaced $n/8$ in flat charts. For a windowed coefficient $w_x$ along $i$ write its color basis element as $[P,Q]$ with norms $\le3$ by weighted shifts. Use equal probabilities $p$ for the choices of shell, chart, axis and color, $1/p\le P_0=8\cdot512\cdot72\cdot110$. For displacement sign $\sigma=\pm1$ average rotations by $\exp(\pm H_x)$ with a common fair sign and
\[
 \begin{gathered}
 H_x=\frac{1200\sqrt z}l\psi_x\cos\theta\,P
 -\sigma\frac{2l\,w_x\sin\theta}{1200p\sqrt z\sin l}Q ,
 \\
 \theta=lx_i+\phi .
 \end{gathered}
\]
Take $\psi=1$ through one extra layer then taper at slope $100/n$. In the chart the link from $x$ to $x+\hat a$ acquires $e^{\pm H_x}e^{\mp H_{x+\hat a}}$. The sign average cancels odd orders. For $\phi=0,\pi/2,\pi,3\pi/2$ with equal weights the quadratic log gives
\[
 -\tfrac p2\mathbb E_\phi[H_x,H_{x+\hat a}]
 =\tfrac{\sigma}2\delta_{ai}(w_x+w_{x+\hat a})[P,Q].
\]
Indeed the two mixed trigonometric means are $\pm\sin(l\delta_{ai})/2$. The difference from the desired coefficient costs $\nu_7z$ in rms by the shell gradient bound. For mean squared rms and maximum speeds divided by $z,D_k^2z$, use 54 tents per edge, $.13D_k^2$ modes per component and factor $1.03$ on squared chords. Both bounds fit
$1.03\cdot36[3\cdot1200^2(1+\nu_4)/8+64P_0 a(3+6b\nu_4)/1200^2]<4.2\nu_{11}$
for $(a,b)=(1,54),(.13\cdot512,1)$ by the product rule. The even log remainder costs $\nu_7$ times site maximum squared, rms and gradient rms ($\nu_6nD_k\sqrt z,\nu_6n\sqrt z,\nu_9\sqrt z$), hence $<\nu_{-52}H^2$ in energy. The gradient error costs $\nu_6n|A'|_2^2$ in mean and $\nu_{11}|\lambda|_\infty|A'|_2$ in rms. Off constants the inverse Laplacian costs $\nu_3n^2$ from rms to maximum by Cauchy--Schwarz on the squared inverse frequencies. Changing the constant links from $F_0$ and absorbing the mean change the divergence by at most $\nu_{-198}|A'|_2$ in rms. Using both bounds on $|A'|_2$ gives $|\lambda|_\infty<\min(\nu_{-92},\nu_{-250}H)$. Use the first bound on the $\sqrt{a_F}$ term in $W_F$ and the second on the volume term. With $\nu_{42}V$ on mean and $\nu_{195}\sqrt V W_F$ on rms these cost $\nu_{-60}H^2+\nu_{-7}a_F$.

\paragraph{Transverse variation at higher momenta.}
We still need to bound the first variation along $h=(1-P_k)h_T$. Here translation invariance cancels the scalar compression against its zero mean before splitting. The absolute derivative is at most $|h|_2(c\sqrt{Va_F}+c' V)
 +\nu_{127}\max_o\sum_i |h_i|u_{i+o}^2$,
where $o$ is the insertion offset and $(c,c')=(\nu_{140},\nu_{-134}),(\nu_{106},\nu_{-165})$ below and above 130. For one defective end use the square-root count at radius $\nu_{60},\nu_{37}$ and the defect-free charge opposite. For defects at both ends use $2\cdot48\cdot.324\cdot8q_b$. Subtract the free sea. Below energy $\eta=\nu_{-102},\nu_{-122}$ count $\nu_4V\eta^3$ modes. Above, use Cauchy with particle and hole count $a_F/\eta$ and the axial Hilbert--Schmidt bound.

To bound the two-defect sum smooth with $L=m^2/(\Delta_F+m^2)$ for positive Laplacian, $m=n^{-.69}$. With $K_F$ the curl inverse on nonconstant modes and $T'$ the integrated nonlinear derivative at $F$,
\[
 h=Lh+(1-L)K_F(Y_a-T'A')-(1-L)P_k K_F(Y_a-T'A').
\]
The first and last terms have maxima $\le100(nm)^{3/2}|h|_2$ and $\le\nu_4D_k10^{-k}u/m^2$. Use inverse bounds $100/m,1/m$ on maximum and $\ell^2$, $|h|_2\le\nu_{12}H\xi$, $\|T'\|\le10^{3-157.5}$. Split curvature at $4\nu_{14}\xi$, then at $\nu_7\xi$ past $H=\nu_{20},\nu_{17}$ respectively. Make this split first in the $F_0$ frame, where $W$ is transverse. With $L_0$ the corresponding smoother, use $W=L_0W+(1-L_0)K'(Y_a-TW)$, putting $L_0W$ in the regular part. Above the indicated $H$ thresholds put $L_0=0$ in this split and use the full inverse as in the divergence estimate. In both cases the correction contracts in maximum and Euclidean norms. Pass both parts through the same integrated derivative from $W$ to $A'$ and apply $T'$ to them separately. Regular maxima in units $\xi$ fit $\nu_{111},\nu_{142}$ then $\nu_{12}n,\nu_{155}$, with exceptional $\ell^2$ norm $10n B_7$. For $y<130,H>\nu_{20}$ directly subtract the last ball at cost $200n^{3/2}10^{-k/2}u$. Cauchy with one $u_i\le1$ on exceptions gives $\nu_{-6}a_F+\nu_{-51}H^2+\nu_{-68}B_7^2$. For $y\ge130,H>\nu_{57}$ replace the $Lh$ bound by shell rms $1.03\cdot10^{l+t_j}\min(1,10^{2l}/n^{1.38})H\xi$. With $\nu_{195}\sqrt V W_F$ this costs another $\nu_{-7}a_F+2\nu_{43}H^2$.

\paragraph{Quadratic changes.}
It remains to charge the second-order changes of the matter energy to excitations and curvature. For Taylor remainders at rms speed $v$ and maximum $v_*$, ordered insertions and the mixed product on defect-free ends cost $6\cdot.081^2(4b^2+b^2)Vv^2/a_c$. Including hopping and join this fits $\nu_{145}Vz$ below 104 and $1.3\nu_{76}Vz$ thereafter, with $Vz\le10^{-127.5}H$. Using $\nu_{125}u_i$ on one or both ends costs $\nu_{257}\sqrt V v_*v W_F$ or $\nu_{428}v_*^2(a_F+\nu_{-550}V)$.

In the term with one defective end we must keep the two parts of $W_F$ separate at the largest volumes. For $y\ge104$, both the nonconstant displacement and its gradient projection have $v\le\nu_{14}H\xi$, allowing the factor eight in the gauge rotation. For the preparation error use $v_*\le\sqrt V v$, giving
\[
 \nu_{257}\sqrt V v_*v\,\nu_{-275}\sqrt V
 \le\nu_{10}V^{3/2}\xi^2H^2\le\nu_{-55}H^2 .
\]
For the coefficient of $\sqrt{a_F}$ use $v_*\le\nu_{18}\sqrt V u$, giving $\nu_{257}V\nu_{18}u\,\nu_{14}H\xi\le\nu_{-34}H$. Indeed the gradient projection on nonconstant modes costs at most $\nu_{12}$ in maximum norm. In the heat kernel estimate above, the two differences at half times cost $\min(4,2/t)$ per direction through $n^2$, followed by the exponentially decaying frequency shells. In a mixed product of constant and varying speeds take the maximum on the constant and the rms on the varying factor.

For actual and gradient changes split the two-defect term at $h_*=\nu_{23}n\xi$ with exceptional norm $h_* B_7$, giving $\nu_{429}h_*^2(a_F+\nu_{-550}V)+\nu_{295}h_*^2B_7^2$. For periods and oscillations at $y\ge104$, averages of $v_*v,v_*^2$ fit $\max(\nu_{22},\nu_{13}D_k^i)z$, $i=1,2$. Through $H=\nu_{16},\nu_{46},\nu_{57}$ two-defect coefficients fit $\nu_{-12}$. Beyond, set one $u_i\le1$ before Cauchy giving $\nu_{361}\sqrt V v_*v W_F$ ($\nu_{352}$ below 104 counting six cores directly). Coefficients on $HW_F$ fit $\nu_{-15},\nu_{16},\nu_2$. Fourteen applications of Young's inequality at $.01a_F$ fit $\mathcal B H^2$, including the derivative.

\paragraph{The gap on the retained fields.}
We now separate the estimate needed to suppress large curvature from the stronger comparison needed to resolve the gap. The minimum weight at $F$ is $1/4$. Even after the fourteen losses of $.01a_F$ and the smaller fractional errors we keep $.1a_F$, spending at most half the face penalty, the enhanced large-$H$ term and $D_s H^2$ with $D_s=8\nu_{-51}$. On $H=1$, $\max q_p\le\nu_{14}\xi$ the exceptional part at $4\nu_{14}\xi$ is empty. We need neither penalty. Here each term $c\sqrt{a_F}$ costs at most $\nu_{-7}a_F+c^2\nu_7/4$. Allow 30 such terms at first order and 14 at second order. The 14 direct two-defect squares cost at most $\nu_{-10}a_F$ each apart from scalar terms, with $\nu_{429}h_*^2\nu_{-550}V\le\nu_{-53}$ even at the largest volume. The two-defect derivative uses its separate $\nu_{-6}a_F$ allowance. The fractional errors fit $\mu=\nu_{-5}$ since $44\nu_{-7}+14\nu_{-10}+\nu_{-6}<\mu$.

Let $H_J(U)$ have lowest two eigenvalues $E_1(U),E_2(U)$ counting multiplicity, and set $E_F=E_1(F)$. Denote by $M_\pm$ the probability averages of flat joined Hamiltonians just constructed, including their gauge conjugations. Measured from $F$, their mean displacements have the indicated signs up to the errors estimated above. With $A_F=H_J(F)-E_F$ the Taylor comparisons give
\begin{align*}
 H_J(U)&\ge M_+-\mu A_F-D_s,\\
 \langle H_J(U)+M_-\rangle_{\Omega_F}&\le2E_F+D_s ,
\end{align*}
where $\Omega_F$ is the flat vacuum. The first right side before $-D_s$ is still a normalized mixture, with weight $p_F-\mu$ on $H_J(F)$, $\mu$ on the scalar $E_F$ and the other weights unchanged. Each flat minimum differs from $E_F$ by at most $2\tau$, $\tau=\nu_{-88}$, comparing both twists to identity. Sum on an orthonormal lowest pair in the first estimate and use the vacuum trial in the second. With $g_{\rm flat}=(1-\nu_{-9}/4)\gamma$ from Eq.~\eqref{eq:band-sharp},
\begin{align*}
 E_1+E_2&\ge 2E_F+(1-\mu)g_{\rm flat}-4\tau-2D_s,\\
 E_1&\le E_F+2\tau+D_s,\\
 E_2-E_1&\ge (1-\mu)g_{\rm flat}-8\tau-4D_s>.9987\gamma .
\end{align*}
For unjoined matter we need only the one-sided twist estimate. Including it in $D_s$ gives $B\ge .1A_F-D_s$, now with $A_F$ the unjoined flat excitation operator.

\paragraph{Estimates on the whole band.}
The penalties control rough fields across the band. For $61\le y<174$ the completed square after trial subtraction retains $6.5\nu_{-43}\sum_j\widehat H_j^2+\nu_{-4}B_7^2-2\nu_{-50}$, tapering $H_j$ linearly to zero on $s/2\le q\le s$. The sum absorbs losses for $H>1$. Half the magnetic energy suffices outside. Through $q\le\nu_{15}\sqrt V\xi$ the initial frame contracts with enlarged $u$, displacement $\le2\nu_{-144}$. Each translated path step uses each link once, so bare charges give $\|\partial_i B\|\le\nu_{134}$ and $B\ge-2V$. Beyond this $.002q^2/\xi^2$ covers matter.

For an invariant Hermitian multiplier $A$ preserving the form domain, compact resolvent gives a maximizing unit vector $\psi\in\operatorname{ran}\Pi$, $\Pi A^2\psi=\lambda^2\psi$, $\lambda=\|A\Pi\|$. Band invariance gives $\operatorname{Re}h(A^2\psi,\psi)=\lambda^2 h(\psi,\psi)$ for the energy form $h$. With $A=e^{4\nu_6\min(1,(\tau-1)_+)}$ the normalized energy rises by at most $\|\sqrt{e_f/2}\,\partial\log A\|_\infty^2$ in the product metric. Test $\tau=8q/s,4\widehat H_j,4\max q_p/t_\infty-1$, $t_\infty=\nu_{14}\xi$. Kinetic costs are $1,2\nu_{-52},1$. The lower bound $.998q^2/\xi^2-86V$ and retained penalties give weighted probability $<1/4$ for $\tau\ge1$. Below 61 use $4q/s-1$ for the global test, omit the middle test and take $t_\infty=\nu_{50}\xi$. The global bound gives weighted mean $q^2\le300V\xi^2$ and probability $\le.48$. For each \emph{fixed} face $p$ delete its row from the square at cost $\nu_{16}$, retaining its magnetic energy. Use $\tau_p=4q_p/t_\infty-1$ on this comparison alone. At $\tau_p\ge1$ the retained energy exceeds $\nu_{90}$, so the same probability bound holds. Since $A=1$ below threshold, $\lambda\le1/\sqrt{.52}$ for each test. Remove the weight before taking the union. Each norm costs at most $e^{-4\nu_6}/\sqrt{.52}$ and even the separate face tests number only $3V<3\nu_{183}$. Hence
\begin{equation}
 \|{\bf1}_{\max\tau\ge2}\Pi\|<\nu_{-700000}.
 \label{eq:patch-field-tail}
\end{equation}

Take $\chi$ to be the product of linear cutoffs between two and three in the global, scale and maximum-face tests that apply, taking the maximum only now for the shorter tori. For $61\le y<174$ its support $\mathcal C$ has $q\le3s/8$, hence $\widehat H_j=H_j$, $H=1$ and $\max q_p\le t_\infty$. Below 61 the corresponding bounds are $q\le s$ and $\max q_p\le t_\infty$. Equality at the face cutoff is immaterial in Haar measure. On $\mathcal C$ the ground state $\Omega$ for $61\le y<104$ satisfies
\begin{equation}
 \int_{\mathcal C} a_F(\Omega(U))\,dU\le\nu_{-56},
 \qquad \ell\le\nu_{-200}.
 \label{eq:middle-stationary}
\end{equation}
Indeed for $61\le y<104$ the unjoined linear residual on $\mathcal C$ costs at most $\nu_{-54}\sqrt{a_F}+2\nu_{-76}$ by $|A'|_2\le\nu_{17}\xi$, and $\nu_{145}Vz\le\nu_{-86}$. Absorb the excess for $H>1$ in the scale penalties before integrating. Use the unweighted bound with $a_F$ homogeneous in the fiber vector. Including the trace loss on the 14 scales, the unjoined scalar error divided by the retained weight is at most
\[
 10(\nu_{-59}+14\cdot1.21\nu_{-59}+100\nu_{-64}+\nu_{-70})<\nu_{-56}.
\]

\paragraph{Returning to the light modes.}
Removing the join releases light modes. On $\mathcal C$ decouple $P$ ($|\theta|\le1/32$) of Sec.~\ref{sec:patch-c}. Errors have at least one $P$ leg and one-particle norm $\le\nu_{43}t_\infty$ apart from negligible tails. For the moment replace all modes in $P$ by the free phase modes. The annulus between the patch and the edge of $P$ is then free. Subtract filled negative traces separately, on unjoined $P$ only above $\eta=\nu_{-53},\nu_{-64},\nu_{-74}$ in the three ranges from $y=61$. Count $\nu_4V\eta^3$ low modes by displacement. Above $\eta$ normal ordering and Cauchy with excitation number $N$ give $\nu_{-6}\eta N+\nu_{62}V\xi\eta^3+\nu_{128}V\xi^2/\eta$, scalar loss $<\nu_{-56}$. Joined and annular modes use their free gap. Test the lowest two exterior states with filled free factors and bound the first energy below using the same subtraction. Thus the exterior and annulus retain gap $.99865\gamma$. The unjoined trial fixes the floor from $B\ge-D_s$. Write $P_{\rm tmp}$ for the projector onto arbitrary patch occupations times the filled annulus and the exterior vacuum. Compression of $B$ to the orthogonal complement of this space exceeds $.9985\gamma$. All these estimates hold at fixed $U$. Let $P_<={\bf1}_{B\le.9984\gamma}$ and $P_\perp=1-P_{\rm tmp}$. With $B_\perp=P_\perp B P_\perp$ and $B_<=P_<BP_<$ restricted to their respective ranges, $X=P_\perp P_<$ solves
\[
 B_\perp X-XB_<=-P_\perp B P_{\rm tmp}P_< .
\]
The inverse integrates $Y\mapsto e^{-t B_\perp}Y e^{t B_<}$ over $t\ge0$, costing $(.0001\gamma)^{-1}<\nu_{49}$. The purely patch term and the filled-sea expectation have zero off-diagonal block. For a leg in the exterior, the Gram matrix of $c_i\Omega$ or $c_i^\dagger\Omega$ on the common exterior vector $\Omega$ is at most the identity by the anticommutation relations. Thus a mixed block $D$ costs at most $\|D\|_{\rm HS}$ per ordering. Indeed, stack the patch operators $\sum_j D_{ij}c_j$ acting on the input and use $\|\sum_j D_{ij}c_j\|^2\le\sum_j|D_{ij}|^2$. An annular excitation on its filled sea likewise gives orthogonal labels, including for a pair of annular legs after normal ordering. The free leg has rank $\le90V$, giving $100\sqrt V\,\nu_{43}t_\infty$ plus hopping tails in all. The same equation on the patch complement compares the vacuum of $H_{\rm m,*}$ to the temporary vacuum, now with the common sea shift canceled and separation again $>.0001\gamma$. Hence $\|(1-P_{\mathcal Y}(U))P_<\|\le\nu_{110}\sqrt V\xi+\nu_{-900}$ almost everywhere on $\mathcal C$. Below 61 the full Fock error $\nu_{102}V\xi$ gives $\nu_{151}V\xi+\nu_{-900}$ instead.

The fixed-link gap does not yet bound the angle of a physical state to $\mathcal Y$, since the electric energy differentiates the matter state. Avoid differentiating $P_<$ by taking $A=\chi F(B)$ with $F$ rising from zero to one on $[.9983,.9984]\gamma$ and triangular derivative of Fourier norm equal to its peak. The scalar derivative of $\chi$ is supported on the tail of Eq.~\eqref{eq:patch-field-tail}. On $\mathcal C$ the kinetic gradient of $F(B)$ costs $\beta=\sqrt V\xi$ times $\nu_{195},\nu_{101},3\nu_{127}$ in ranges divided at 104 and 130. Below 104 use bare derivatives. Later only blocks touching $P_<$ contribute. On unit inputs in $P_<$, $a_F<\nu_{-42}$, so bare and inserted arrays cost $\nu_{21}\sqrt V+\nu_{193}W_F$. In rms over translations, telescoping the paths adds at most $2000q_b^2\nu_{41}(20\sqrt z+\nu_{13}\xi)$ per placement, since each step samples the same mean squared link displacement. For an angular derivative $C_i$, $\|C_iP_{\mathcal Y}\|=\|C_i v\|$ for every unit $v\in\mathcal Y$ in the fiber. Indeed $C_i$ acts trivially on the patch, and the complementary vacuum is common. Thus when $P_<$ is nonzero we can test all derivatives on the same normalized projection of one unit vector in $P_<$ onto the target. Returning twice costs $6\nu_{129}(\nu_{110}\sqrt V\xi+\nu_{-900})$ per axis. Restricted derivative norms in quadrature are below $\nu_{39}\sqrt V,\nu_{78}\sqrt V$. Duhamel gives $\beta$.

Now $\Pi$ acts on the full physical Hilbert space. Write $dA$ for the array $\sqrt{e_f/2}\,\partial A$ and let $\mathcal D$ include all partition components. For $v=A\psi$ the product rule and the maximizing identity give
\[
 h(v,v)-\lambda^2 h(\psi,\psi)
 =\operatorname{Re}\big(\langle\mathcal D v,(dA)\psi\rangle-
 \langle(dA)v,\mathcal D\psi\rangle\big),
\]
with partition factors understood on both sides of each pairing. This uses pointwise commutation of $A$ with matter. We retain $\|\mathcal D v\|^2$ on the left. The scalar margin exceeds $\nu_{-47}$ and $\|\mathcal D\psi\|\le\nu_{-21}$ over partitions. Absorbing the mixed term with $\mathcal D(A\psi)$ gives $\nu_{-47}\lambda^2\le6\beta^2+\nu_{-21}\beta\lambda+\nu_{-600000}$. Since $1-F(B)$ takes values in $P_<$, Eq.~\eqref{eq:patch-field-tail} and the fixed-link estimates give
\[
 \begin{gathered}
 r=\|(1-P_{\mathcal Y})\Pi\|\le\|(1-\chi)\Pi\|+\lambda\\
 {}+
 \mathop{\rm ess\,sup}_{U\in\mathcal C}\|(1-P_{\mathcal Y}(U))P_<\|<1 .
 \end{gathered}
\] Projection into $\mathcal Y$ is injective. The canonical principal-plane rotation to the image preserves symmetries and has log norm $\arcsin r\le20r$. This is below $\nu_{-89}$ on the sequence, giving $\eta_1<\nu_{-20}$ and $\Delta(O)<\nu_{-69}$. Otherwise use $\nu_{-64}$ below 61 then $\nu_{-18},\nu_{-84},64\nu_{-9}$. Weighting by the torus diameter costs only $(10n)^{.02}$.

\paragraph{Large volumes, $y\ge174$.}
At these volumes we need a test that detects an excitation outside the patch without counting light particles. We move the light occupations into a spectator and undo the preparation of the remaining vacuum. In this basis we can test for departures from the pins locally. Call the original matter $A'$ and append a copy $B'$ and reflection $C'$ on the same links. In either pair $A'C'$ or $B'C'$ the pins are the prescribed site singlets of Sec.~\ref{sec:patch-c}, with constant registers and the negative modes of $\sigma_x\otimes S_0$ filled. Let $o_{\rm aux}$ be their product on $B'C'$. With joined preparation $W=W_{\rm s}Z_1$, the test $U_j=W_{A'C'}^\dagger \mathcal R_j W_{B'C'}$ exchanges light occupations into $B'$ before testing $A'C'$ against pins. Define $\mathcal Y_j$ as $\mathcal Y$ with $t_\infty=\nu_{-362}$ and radius increasing from $r_1=3.25/256$ to $r_\infty$ in steps proportional to $(j+1)^{-2}$. On $\mathrm L$ the skew generator of $\mathcal R_j$ has $A'B'$ block $\pi/2$ through $r_j$ in absolute eigenphase of $Q$, tapered by $S$ to zero at $r_{j+1}$.

Commuting projectors detect $q_p\ge t_\infty$ or $A'C'$ pin defects. Inputs in $\mathcal Y_j\otimes o_{\rm aux}$ pass after $U_j$ since the join ends at $3/256$ and the taper rotates identical seas. On the common kernel $U_j^\dagger$ restores the joined vacuum before undoing the exchange, which leaves $A'$ untouched beyond $r_{j+1}$. Thus $A'$ lies in $\mathcal Y_{j+1}$ with arbitrary spectators.

Let $\Pi_z$ project onto any failure anchored in block $z$. Form blocks from half-open intervals of length $\ell=n/\lceil n/b_{\rm rec}\rceil>.9999999b_{\rm rec}$, $b_{\rm rec}=\nu_{161}$.

Test conjugation at $j,j+1$ in either direction adds radius $R_j(t)=(j+2)^{13}(A_*t^8+B_*\lceil t/14\rceil^7)$, $A_*=7(4^8L+\nu_{136})/32$, $B_*=21\nu_{147}$, with error $e^{-100000t}$ per cell for contractions and integral $t\ge1$, $L=7\nu_{143}$.

For $J=j+1,u=\lceil t/14\rceil$ truncate raw and exchange Fourier orders at $\nu_{32}J^4u^2$, polar orders and exponential series at $\nu_{74}J^4u^2$. Taper width $>\nu_{-5}/J^2$ gives exponents $>\nu_7 Ju$. Through $3\nu_6Ju$ factors per leg a conjugated exchange row reaches $D=\nu_{147}J^{13}u^7$. Duhamel beyond $3D$ sums $e^{-6\cdot10^6Ju}$ against $\nu_{24}(u+1)(6D(u+1))^3$ per annulus. In each correction weight shells $i\le v=4Jt$ by $e^{5000i^8/v^7}$. Rates $<\nu_{-24}$ then $e^{-10000(i-1)}$ give error $e^{-17000v}$ at $Lv^8$ including omissions. Other steps add $4\nu_{136}(Jt)^8$. At stage one $v=18p,u=p,t=5p$ give radius
$(2L\,18^8+3\nu_{147}2^{13}/4+4\nu_{144})p^8$
for $p\ge4$ and error $e^{-270000p}$.

\paragraph{Bounding the failure amplitude.}
Resetting a defective cube to the pins saves at least the lower bound on the excitation energy up to boundary and electric terms. We estimate these costs on a slightly wider band, reserving the difference $.0025\gamma$ for the energy filters below. On unit physical inputs $\phi$ through $w=.9975\gamma$ with pins put $\zeta=U_1\phi$. The smooth column $q$ contains the block pin failure projector and, per anchored plaquette, the normalized integral of $t^{20}(1-t)^{20}$ from zero to $q_p^2$ rescaled from $[(t_\infty/2)^2,t_\infty^2]$ to $[0,1]$ and clipped there. Thus $\Pi_z\le q^\dagger q$.

To limit boundary effects average cubes $\Lambda$ over integer radii $h=51\nu_{159}$ to $2h$ (overbar). Let $P_D$ detect any $A'C'$ defect in $D$ and $X(D)=\nu_{-87}\sum_{T\subset D}P_T$ count all defective translates of an $\ell_T=\nu_{29}$ cube, normalized to one per isolated interior defect. Set $a_J=.99875\gamma$, $\xi_d=26\nu_{-6}\delta$, $\nu=.147\delta$ and $b_*=\max_{\phi,\,{\rm center}}
 \overline{\langle\zeta,(a_J P_\Lambda+\xi_d X(\Lambda))\zeta\rangle}.$
Fix a maximizing input and center. Append a passive pair $D'$ isomorphic to $A'C'$ with its usual gauge action and product pin. We include both sets of spectator pins in $\phi$ and let $U_1$ act trivially on $D'$. The reset replaces the interior of $A'C'$ by its pins while storing the removed excitations in $D'$. Write
\[
 \begin{gathered}
 J_\Lambda=\operatorname{Swap}_{\Lambda}(A'C',D')P_\Lambda,
 \\
 Z_\Lambda=U_1^\dagger J_\Lambda U_1,
 \qquad \psi_\Lambda=Z_\Lambda\phi ,
 \end{gathered}
\]
using the graded swap. After undoing the test, $B'C'$ may itself carry defects. Keep the actual output count
\[
 x_B=\overline{\langle\psi_\Lambda,X^{B'C'}({\rm all})\psi_\Lambda\rangle},
 \qquad b=b_*+\xi_d x_B .
\]

For a completed field $U'$ use the joined energy in the pin basis
$K_J[U']=W[U']^\dagger(H_J[U']-\min H_J[U'])W[U']$.
On the original link space write $K=aH-E_0$, acting on links and $A'$ alone, and set
\[
 \begin{gathered}
 \bar H=K+K_B,\\
 K_B(U)=\begin{cases}
 K_J^{B'C'}[U'(U)] & q_{\max}\le .70 t_\infty,\\
 N_{\rm def}^{B'C'} & \text{otherwise}.
 \end{cases}
 \end{gathered}
\]
Here $q_{\max}$ is the largest chord within $9H_c$ of the center, $H_c=\nu_{162}$. We construct one admissible $U'(U)$ below for every radius in the average. The added term is positive, acts by multiplication in $U$ and annihilates $\phi$. The fresh pair has zero Hamiltonian. The electric term differentiates $Z_\Lambda$ on the original links. No derivative acts on $K_B$, its cutoff or the completion.

Maximality gives $\overline{\|Z_\Lambda\chi\|^2}\le (b_*/a_J)\|\chi\|^2$ throughout the pinned band. Apply this to $\phi$ and $K\phi$, with $\|K\phi\|\le w$. The identity $[\bar H,Z_\Lambda]\phi=\bar H\psi_\Lambda-Z_\Lambda K\phi$ and Cauchy--Schwarz give
\begin{align*}
 0\le {\cal S}={}&\overline{\operatorname{Re}\langle\psi_\Lambda,
 [\bar H,Z_\Lambda]\phi\rangle}
 -\overline{\langle\psi_\Lambda,\bar H\psi_\Lambda\rangle}
 +w b_*/a_J .
\end{align*}
We will bound the commutator from above by the negative of the energy removed, and the output energy from below using the charge penalty. We suppress the index $\Lambda$ in individual matrix elements.

\paragraph{Energy saved by the reset.}
To bound the commutator from above we need only matter and electric terms since $Z$ commutes with the magnetic term. Equation~\eqref{eq:band-rough} bounds moment roots of $q_p$ and $L_i=-ig_0^2\partial_i$ through $\nu_6$ by $F=.36t_\infty$, so plaquettes contribute $<\nu_{-10000}$ to $\|q\zeta\|^2$. In local comparisons discard $q_{\max}>.70t_\infty$, allowing $.718,.74,.75$ on shifts and arcs. Cauchy with $L_i^2$ leaves tails $<\nu_{-1400}$ after $\nu_{495}$ choices and three derivatives at $\nu_{13000}$ each.

The joined gap requires admissibility everywhere, whereas we have excluded large plaquette fluctuations only locally. After differentiating $Z$ we therefore complete the local links to a common admissible field for both pairs and all reset radii. Within $r=4.4H_c$ take the unitary polar factor of the mean of transports 123 and 321 from the center. They differ by $\le3r^2q_{\max}$, so halving relative eigenangles preserves the determinant. Appending an edge costs $2r$ interchanges across both paths and polar projection a factor $(1-1.5r^2 q_{\max})^{-1}$, giving Frobenius edge logarithms $\le D=4.401H_c q_{\max}$, or $.149\nu_{-199}$ in the metric. Outside, clip vertex coordinates at $\pm r$, pull back these logs (zero on collapsed edges) and taper linearly to zero at midpoint maximum distance $8.9H_c$. On an uncollapsed face only a fixed coordinate can exceed $r$. Thus even scaling the entire extension from zero, all four logs have a common multiplier $s\in[0,1]$. Two differentiations bound the chord by $sq_{\max}+8s(1-s)D^2\le q_{\max}$. On a collapsed face the surviving edges retrace each other with chord error $\le D/(4.5H_c)$. Undo the vertex rotations, extended by identity outside.

For both derivative arrays first localize the test by normalized trace and Haar average on the exterior. Filter, exchange and trial orders $61j,j,20j$ give initial radius $1.9\nu_{159}<.04h$ and error $e^{-940000}$ in value including center counts. Differencing at step $e^{-320000}$ with the third derivative bound of Sec.~\ref{sec:patch-c} gives error below $e^{-100000}$ through two derivatives. Static orders through 20 fit by Sec.~\ref{sec:patch-c}, with tail $e^{-17000(j-1)}$ thereafter. At the completed links the sum of comparison matter on $A'$ and $K_B$, conjugated by $U_1$, is $K_A=K_J^{A'C'}[U']$ plus matter on $B'$ and a scalar. Indeed the exchange transfers the entire join and otherwise mixes identical free modes. The latter two terms commute with $J$. We can make this substitution locally inside the commutator since both links and all localized rows agree there, apart from the hopping difference estimated below. Outside the retained region use the summable tails, counting all centers in each successive support before summing.

For an even matter term $O$ ignoring $D'$, and \emph{both} inputs $\zeta,v$ pinned on $D'$,
\[
 \langle J\zeta,[J,O]v\rangle
 =\langle P_\Lambda\zeta,(O-E_{\Lambda^c}O)v\rangle .
\]
Indeed the swap sandwiches $O$ between interior pins, giving $P_\Lambda(E_{\Lambda^c}O)P_\Lambda$ on contraction. Here $E_D$ sets sites outside $D$ to pins. For the energy commutator the sign is reversed. A centered row supported inside $\Lambda$ contributes its negative expectation and one outside contributes zero. Thus the saving is the expectation of $E_\Lambda K_A$ up to crossings.

To specify the state in this compression, let $\iota_\Lambda$ embed the interior pair by adjoining pins outside. Form two unnormalized density matrices on a full pair,
\[
 \rho_I=\iota_\Lambda\,\operatorname{Tr}_{\rm rest}
 |\zeta\rangle\langle\zeta|\,\iota_\Lambda^\dagger,
 \qquad
 \rho_D=\operatorname{Tr}_{(D')^c}|\psi_\Lambda\rangle\langle\psi_\Lambda| ,
\]
tracing down to the interior $A'C'$ in the first expression and keeping the links fixed in both. Up to relabeling, $\rho_D=P_+\rho_I P_+$ because $U_1^\dagger$ ignores $D'$. In particular their expectations agree for every form annihilating the pin on both sides. The first embedding computes the energy saved, the second the charge removed. They draw on the \emph{same} energy. Write $[O]_I,[O]_D,[O]_B$ for expectations in these states and on $B'C'$ in $\psi_\Lambda$, respectively, integrated over the links and averaged over radii. With $X=X({\rm all})$,
\[
 \begin{gathered}
 p=[P_+]_I,\quad x=\overline{\langle\zeta,X(\Lambda)\zeta\rangle},
 \\
 x\le [X]_I=[X]_D,\quad b_*=a_Jp+\xi_d x .
 \end{gathered}
\]
The inequality allows test cubes straddling the boundary.

A centered row of radius $s$ crossing the boundary costs at most three times its norm times the local failure probability, from the two terms of the swap identity and the interior compression. It crosses for a fraction $\le2(s+1)/h$ of radii. Cover the enlarged region by eight radius-$1.04h$ cubes at offsets $\pm1.03h$. Each is included in over $.96$ of the cubes averaged at its own center. Hence with $M_1$ of Sec.~\ref{sec:patch-c} the matter commutator obeys
\[
 \overline{\operatorname{Re}\langle\psi,[B+K_B,Z]\phi\rangle}
 \le -[K_A]_I+\frac{51M_1}{h\xi_d}b_*+\mathcal E_{\rm hop}+\mathcal E_{\rm loc}.
\]
Here $K_A$ on discarded fields may likewise be set to $N_{\rm def}$. The last errors cover the hopping change, localization and discarded fields. Only the energy commutator has used the crossing estimate.

\paragraph{The physical energy of the output.}
The reset preserves joint Gauss invariance. The original links and matter can nevertheless carry charge balanced by the two spectator pairs. To bound $K$ on $\psi$, divide each axis as equally as possible into $\lfloor n/K_c\rfloor$ intervals, $K_c=\nu_{86}$, translating uniformly. Let $Y$ transport both spectator pairs to the midpoint roots along coordinate paths in boxes meeting the radius-$4h$ cube. It is defined on all fields. Only the root rotates in each collected box. Untouched spectator sites outside this region contribute only the spatial tails of $Z$, since the input there is pinned.

Apply Eqs.~\eqref{eq:charge-cost} and~\eqref{eq:unrestricted-charge} to $Y\psi$ on the unrestricted original system. If $C_i=-iY^\dagger\partial_iY$ and $L_i=-ig_0^2\partial_i$, averaging also over partitions gives
\begin{align*}
 \overline{\langle\psi,\bar H\psi\rangle}
 &\ge [K_B]_B-\overline{\langle Y\psi,\mathcal P Y\psi\rangle}-\overline{\mathcal T},\\
 \mathcal T&=\tfrac1{10}\sum_i\operatorname{Re}\langle L_i\psi,C_i\psi\rangle
 +\tfrac{g_0^2}{20}\sum_i\|C_i\psi\|^2 .
\end{align*}
Only the electric energy changes in $K$. The added energy stays on $\psi$. At each root the representation of the original system is dual to a constituent of the spectator product. Thus $d$ is at most the sum of the two spectator lengths. A center charge requires at least one defect.

\paragraph{The register cost of a charge.}
We explain how the register reserve in Sec.~\ref{sec:patch-c} controls the lengths, including when a box cuts a rotation. On one pair let $\mathcal Q=1.5\lambda\sum_D d_D$ in the constant frame, summing over all boxes $D$, and $R=R_{\rm reg}$ in flat trial coordinates. Positivity permits inclusion of uncollected boxes here. We use the form bound
\[
 \begin{gathered}
 \mathbb E_{\rm boxes}\mathcal Q\\
 \le
 (2.4\lambda q_b+240\lambda f q_b\mathcal V(\nu_{14}))R+
 \nu_{-55}X,\\ f=52\nu_{13}/K_c .
 \end{gathered}
\]
The second coefficient on $R$ is the face allowance already deducted in Sec.~\ref{sec:patch-c}. The first is $<.31\delta$ for the actual $\lambda$.

Here are details of the conversion to length. Test each partial sum of a highest weight with the traceless diagonal matrix $T$ obtained from a rank-$j$ coordinate projection by removing its mean. For each symmetry image $g$ project $T$ onto the conjugate of the $\mathrm{SU}(4)$ stabilizer of the ordinary reference orientation. This is compression to four colors followed by trace removal there, so the defining norm is at most one. Its mean is $(15/24)T$ by adjoint invariance and trace. In trial coordinates let $S=W_{\rm s}^\dagger g\widehat V$ at flat links with the ordinary preparation $\widehat V$ on the two copies. Fermion-only factors on the right cancel on register observables. The total charge in the projected direction equals the $S$-transform of the old register and fermion charges in the pulled-back direction. This follows from simultaneous covariance of the singlet trial and stabilizer covariance of the ordinary smooth path. Sampling errors on the $\nu_{62}$ lift are $<\nu_{70}$ on the summed charge by the sampling estimate of Sec.~\ref{sec:matter-d}, even counting the full charge norm. Include the change of sign for antiunitary conjugation of generators.

Use the same restriction to radius $\ell_T$ and pin compression as for $R$, denoting the resulting one-site terms by primes. In both signs the transformed register charge satisfies $\pm A_i'\le D_i'\le q_b R_i'$, where $D_i$ sums the six harmonic degrees, using $q_b$ on inactive registers. This follows by tensor degree before applying the positive maps. To select a box, average over one common exterior color rotation. It kills exterior site charges in the total-charge identity. On transformed terms use dynamic radius $a=4\nu_{13}$ at fixed flags, retaining all mask controls. An entirely exterior $A_i'$ vanishes under this average up to the restriction errors, since the global average includes its stabilizer average. An interior term uses $q_b R_i'$ directly. On crossing terms keep the exterior average of $D_i'$. After averaging over $g$ each positive bound, with the exterior average still in place, commutes with rotations of the box. Indeed the exterior average commutes with the exterior action and the full mean with the global action. Evaluating on highest vectors thus bounds $d_D$ on each multiplicity space, with factor $24/15$. This accounts for $2.4\lambda$.

To localize the errors in this identity, split into minimal boxes of one or two intervals per axis of lengths $3\ell_T$ to $3.01\ell_T$ so a term meets at most two per axis. Use exterior pin expectations and the six alternating face differences of Sec.~\ref{sec:patch-b}. Apply each map on the lift before pin compression. At most $\nu_{93}$ centers enter, each fermion charge costs $<\nu_{10}$, and the normalized local restrictions and pin errors are $<\nu_{-260}$ by Sec.~\ref{sec:matter-f}. The residual after compression annihilates the pins, so its norm multiplies the nonempty event on the box. At most eight collection boxes meet its collar. The sum of these events is at most $512X$ by covering with translated $\ell_T$ cubes. Including the factor 64 for face differences the resulting charge cost is below $\nu_{-57}X$.

A crossing center occurs with expected multiplicity $\le13a/K_c=f$. For any product $h'$ of site rotations we use
\[
 h'^\dagger D_i' h'\le3\nu_{89}P_{B(i,2\ell_T)}
       +6q_b\sum_{|j-i|_\infty\le\nu_{14}}R_j' ,
\]
with $B(i,r)$ the radius-$r$ cube. To see the first term, undo $S$ and test $D_i S^\dagger h'S$ on registers constant through $\nu_{14}$. Keep active angular dependencies there and all static masks. Equation~\eqref{eq:ang-radius} applied successively gives dynamic reach $2a$ on this product. Shorten varying rows at $d=210000$ by the series through order 640 ($640^2/2+4<d$, $2\cdot28\cdot1920\nu_{40}(.285)^{640}<\nu_{-300}$). In Duhamel, freezing farther angular rows outside $\nu_{14}-d$ changes the conjugated normalized degree by $<\nu_{-78}$, using the unshortened evolution for the commutator and summing the crop errors once. A site rotation preserves both the sphere measure and harmonic cutoff.

For clarity, the integrated norm of a varying row is $\le\nu_{12}$, and the $L^2$ norm of its second derivative in one angular plane is $\le\nu_{78}$. For the latter bound the inverse least singular value $s$ of the incident lists before adding the uniform reference has $\Pr(s>t)\le\nu_{25}t^{-5}$ by exposing the largest random coefficient and projecting on five normal coordinates. The inverse reference distance $s'$ has conditional tail $\le48\nu_7 t^{-4}$. The disk of radius $\nu_{-8}/(4ss')$ in the resolvent and phase formula bounds the derivative by $2\nu_{52}(4ss')^2$ before integrating the reference. Use $\mathbb E s^4<\nu_{26}$ and $\mathbb E((s')^2\mid s)<\nu_{10}$. For a row $G$, Taylor on a rotation circle gives $\|G'\|\le2\nu_{12}/s+s M\|G''\|$ for step $s>0$, where the forward maximal average $M$ costs $2\sqrt{24}$ on $L^2$ by the centered estimate of Sec.~\ref{sec:matter-d}. Minimizing gives $\|G'\|_{L^4}\le\sqrt{80\nu_{12+78}}<\nu_{46}$. For $m=100\mathcal V(d)$ incident rows put $u=m\nu_{46}$, $c=u^2+m\nu_{78}$. Duhamel gives second derivative $c$ on the constant input. The sphere Laplacian and a telescoping sum over omitted harmonics as in Eq.~\eqref{eq:ang-charge} now cost at most
\[
 1000u+6q_b[6\mathcal V(\nu_{14})45c(1+2m\nu_{12})/q_b^2+\nu_{-78}]<\nu_{89}.
\]
For the return to the local operators take the \emph{common} projection $F=P_{B(i,2\ell_T)}$. Both $h'^\dagger D_i'h'$ and every $R_j'$ here equal their own compressions by $F$, since their supports fit and site rotations preserve the pins. On the lift split $w=S^\dagger Fv$ by the projector $P_0$ onto the old constant registers through $\nu_{14}$. With $W=S^\dagger h'S$ and $D=W^\dagger D_iW$, the terms $DP_0+P_0D(1-P_0)$ cost $2\nu_{89}\|w\|^2$ by the column estimate. The remaining term is bounded by $6q_b(1-P_0)$, hence by $6q_b$ times the sum of failed-register tests. Restore $S$ and use the primed tests inside $F$. The restriction and pin estimates for Eq.~\eqref{eq:band-register} give error $<\nu_{-100}$ in norm per site after dividing the degree by $6q_b$. Indeed $D_i^2\le6q_b^2R_i$ before restriction, so taking a square root of the failure bound suffices for the degree on either pin leg. Even $12q_b[1+\mathcal V(\nu_{14})]\nu_{-100}<\nu_{89}$, covering the return on $Fv$. This proves the displayed comparison without comparing distinct pin compressions by order. The first term sums to at most $3\nu_{89}\mathcal V(4\ell_T)X$ before multiplying by $f$ and $2.4\lambda$. This proves the stated form bound.

\paragraph{Changing the frame and transporting the spectators.}
The register reserve is tested on $U_P$ of Sec.~\ref{sec:patch-c}. To pass the charge inequality to that vector first bound the change in $\mathcal Q$ along $U_P$ on the full pair. Use $r_c=2\nu_{13}$ and $s=146\nu_9$ of Sec.~\ref{sec:patch-c}. Covariance bounds the diagonal charge length of the degree-12 Taylor polynomial of $k_z$ by 12, one adjoint per derivative. For each of $m$ sites of the $s$-ball outside the central box allow $9.61q_b$ on the other boxes, counting six registers and fermions on both sides with $d=4/5$ per defining factor. Tensor reciprocity gives $12+9.61q_bm$ on the central box. These estimates survive pin sandwiching. A matrix of width $u$ connects lengths differing by at most $u$, so Bernstein's inequality for conjugation by $\exp(5itd)$ gives a commutator bound $u$ times its norm. When the larger ball is cut charge the full width on $k_z-E_s k_z$. On $E_s k_z$ use $\mathbb E m\le3s(s+1)(2s+1)^2/K_c$ by summing coordinate cut probabilities. The local pin factors sum to at most $\ell_T^3 X$ by containment. With the dilation under $U_P$ of Sec.~\ref{sec:patch-c} this costs per $X$
\begin{align*}
 &1.51\lambda\ell_T^3[24\cdot.016\nu_{-52}+9.61q_b C]<7.6\nu_{-51},\\
 C&=\mathcal V(r_c)(\nu_{-220}+6(r_c+1)\nu_{-119}/K_c)\\
 &\quad+6s(s+1)(2s+1)^2(.0048\nu_{-52}+\nu_{-220})/K_c .
\end{align*}
Here $\nu_{-220}$ covers the Taylor tail with $\nu_{180}$ per derivative.

For transport we must bound $\overline{\mathcal T}$ without a sum of bare kinetic energies over the volume. The part of $C_i$ due to one pair-site annihilates its pin on both sides. To use these projections also on the differentiated side, replace $L_i$ on $\phi$ by the polynomial $f_i=\eta\arcsin(\sin(L_i/\eta))$ through degree 65535 in the sine, $\eta=1.1t_\infty$. The error is at most $3\eta(F/\eta)^{65536}$. In $L_i Z\phi$ keep $f_i\psi$ and bound the two commutators with $Z$ separately. The shifts commute with pins and have first absolute moment $\le363g_0^2$ by the arcsine series. Each path has length $\le1.51K_c$. On each edge the generator column over 24 directions costs $13q_b$ in Casimir norm. The change in $d$ from rotating one site costs at most this times its angle by the adjoint width one. Cauchy on the clipped column gives displacement and electric cost per defect bounded by
\[
 1.51K_c\,13q_b(1.5\lambda\cdot.149\nu_{-199}
          +.8\sqrt{24}\pi\eta/2).
\]
In the connection square each edge occurs at most $2(2K_c+1)^3$ times, so Cauchy costs at most $g_0^2\,2(2K_c+1)^3(13q_b)^2\,1.51K_c/20$ per defect. Allow $7\nu_{-150}+2\nu_{-155}$ for this square, Young's inequality, center charges and fermions, bringing the total below $\nu_{-149}$. For the commutators use local derivative $\le\nu_{271}$ on the enlarged arcs. The absolute part of Young's inequality fits $\nu_{-74}$ since $3\cdot162+171+2(86+124+271-848)+74+1=-2$. Outside $4h$ sum the spatial tails with the volume of each successive support. Thus, with $N=N_{\rm def}$,
\[
 \begin{gathered}
 \overline{\langle Y\psi,\mathcal P Y\psi\rangle+\mathcal T}
 \\
 \le [\mathcal Q+\nu_{-149}N]_D+[\mathcal Q+\nu_{-149}N]_B
     +\nu_{-74}+\nu_{-1400}.
 \end{gathered}
\]
The box average on $\mathcal Q$ is understood. On discarded fields use the full site charge bound $20\lambda q_b N$ directly, without a comparison of frames. This estimate uses the actual unrotated auxiliary output throughout.

\paragraph{Net energy removed.}
The completed field has a single frame with link displacements $\le.149\nu_{-199}$. We can therefore apply the stronger form of the pin estimate \emph{before} the final relaxation in Eq.~\eqref{eq:band-pin}. For one full pair in this frame the starting coefficients in Eq.~\eqref{eq:band-register} are $.999375\gamma$ on $P_+$, $2\nu_{-149}$ on $N$, $8.36\nu_{-5}\delta$ on $X$ and $.840\delta$ on $R$. Passing to $U_P$ leaves the first projector invariant, loses $.004$ relatively on the site count and less than $.0001$ on the cube count, and leaves $.838\delta$ for $R$ on the rotated input after the face allowance. This pays the register part of $\mathcal Q$. Per $X$ the change of the energy costs $1.35\nu_{-51}$, charge motion $7.6\nu_{-51}$ and the remaining face error $<2\nu_{-55}$. Their sum is below $1.3\nu_{-50}$. Restoring the centered derivative costs $<\nu_{-53}$ per $X$. Even allowing six such errors and the chart loss of Sec.~\ref{sec:patch-c} gives
\begin{align*}
 K_J[U']-\mathcal Q-\nu_{-149}N&\ge a_J P_++3\xi_d X,\\
 4000 M_1/h+6\cdot1.3\nu_{-50}+\nu_{-53}
 &<8\nu_{-5}\delta-3\xi_d .
\end{align*}
Here and below the inequality for $\mathcal Q$ is after the independent box average. The chart allowance is unnecessary on this global completion. On discarded fields the chosen site penalty suffices directly since $P_+,X\le N$ and $\mathcal Q$ is bounded by $20\lambda q_b N$.

Apply the full-pair bound first on $\rho_I$, using $[\mathcal Q+\nu_{-149}N]_I=[\mathcal Q+\nu_{-149}N]_D$, then on the actual $B'C'$ output. The three counts $x,[X]_D,x_B$ cost at most $2[X]_I+[X]_B$. Thus no second gap is credited for the fresh pair. With $\mathcal E$ denoting the remaining electric commutator, hopping and absolute errors, we obtain
\begin{align*}
 \mathcal S&\le w b_*/a_J-a_Jp-\xi_d(x+[X]_D+x_B)
       +.000025b_*+\mathcal E\\
 &\le -(1-w/a_J-.000025)b_*-(b-b_*)+\mathcal E .
\end{align*}
We used $51M_1/(h\xi_d)<.000025$ for crossings. Since $1-w/a_J>.00125$, even after charging $.000025 b$ for terms with defects on both sides, the saving exceeds $b/6000$. The next estimates bound the terms that could still compensate it.

\paragraph{Columns out of the pins.}
Electric derivatives of the test can excite pins. With $K_i=(\partial_i U_1)U_1^\dagger$ the electric commutator pairs $J\zeta$ with
\[
 -\tfrac i{10}[J,K_i]U_1L_i\phi
 -\tfrac{g_0^2}{20}([J,\partial_iK_i]+[[J,K_i],K_i])\zeta
\]
summed over link components $i$. Separate transitions from pins to their orthogonal complement, dropping scalars. Use the same pin projection on each zero-padded cube of side $p_c=21\cdot199\nu_{142}$ for column and subtraction. Radius $a=505\nu_{143}$ covers half the side and two corrections of radius $(1425+5)\nu_{142}$ by exponential weighting at $32.5/(5\nu_{142})$, growth $<80$. Differencing at step $\nu_{-4840}$ with tails $\nu_{-9098}$ and second derivative sums $\nu_{1040}$ leaves error $<\nu_{-3300}$ for $\nu_{470}$ choices.

A derivative of the vacuum contains one inverse excitation energy. To bound its squared norm we majorize the inverse square by the spectral weight of a commutator of short duration. To sum columns without a volume factor, take a Euclidean unit link variation in one such cube ($<\nu_{442}$ components). The joined vacuum $\Omega$ of energy $E_J$ has perpendicular derivative $-(H_J-E_J)^{-1}_\perp(\partial H_J)\Omega$. Integrate the vacuum commutator of angular source derivatives, the second evolved for $sT$, against $(1+\sigma(1-s))/(2i)$ on $[0,1]$. At energy $t/T$ its real symmetric weight satisfies $[t(1-\cos t)+\sigma(t-\sin t)]/t^2
 \ge .499(T\nu)^3/t^2,\quad t\ge T\nu ,$
for $T=8\nu_7,\sigma=\nu_{-50}$ by splitting at $.01$. The tilt removes zeros at multiples of $2\pi$. Sample one component uniformly on a randomly translated mesh of $\lfloor n/p\rfloor$ points per axis, $p=336000000001$. By positivity after integration, Jensen bounds the norm by the restricted absolute row bound times the reciprocal sampling probability $72(n/\lfloor n/p\rfloor)^3$. Double for complex variations.

At radius $u=36000$ with $k$ preceding axes count $u(2u+1)^{2-k}$ endpoints and $u(2u+1)^k$ centers. At $k=0$ vary endpoints together. The maximum inverse pole distance has rms $<7330$ by integrating the union bound $2u(2u+1)^2\cdot15264\,t^{-5}$. The factor $15264=8\cdot53\cdot3\cdot12$ accounts for cubes, faces including centers, parameter faces and cap bound. At $k=1$ vary one endpoint, conditioning on the others. Five normal coordinates give inverse fourth moment $\le16$ by $\mathrm{Beta}(5/2,5/2)$, maximal at zero shift. A tangent fourth moment $\le1.5$ gives product rms $\le24^{1/4}$.

At flat links differentiating $\dot U=[\dot P,P]U$ gives $U^\dagger\partial U$ as the endpoint difference of $U^\dagger[\partial P,P]U$ plus integrated $U^\dagger[\dot P,\partial P]U$ for each projector connection. With resolvent bound $\kappa=2.34$, put $v=16\kappa$, $a_1=50\kappa$, $p_1=512\cdot19^3\kappa$, $q_1=p_1(32+64\kappa)$, $z_1=p_1(100+200\kappa)$. The contractions use
\begin{align*}
 B_1&=a_1(1+v),\quad C_1=v a_1p_1+a_1q_1+v z_1,\\
 D_1&=(1+v)z_1+2a_1p_1+a_1q_1\\
 &\quad+2(q_1+2v p_1)(10+B_1),\\
 f_l&=1.57p_1(1+v)+32(15+16\cdot19^3),\quad f_s=3.14p_1v .
\end{align*}
Here $1.57$ covers $2\sqrt2\,24^{1/4}/4$ for spatial and edge normalization and the half lift after resolvent integration. At $k=1$ the strip of $Y=u(2u+1)$ sites meets at most four corners per cube. Let $N$ count nonconstant strip registers and $N'$ omit the $\le64$ sites in cubes touching the differentiated endpoint. Conjugating by $e^{\tau N'}$ costs $w_\tau=[1-\kappa(e^{4\tau}-1)]^{-1}$ per resolvent by geometric summation. At $\tau=.04,.06$ the lifted and scalar bounds are $\nu_{168}e^{212},\nu_{36}$ respectively ($16\kappa w_{.04}^3e^{.16}<212$). For $N>15532,1532$ respectively, $e^{-\tau(N-64)}$ reduces each below one.

The fermion and register bounds for $k=0,1$ are $12\delta$ times
\begin{gather*}
 u\big(\nu_9(10+7330 B_1),7330(D_1+2C_1)\big),\\
 Y\big(2000 f_l,15532 f_l+1532 f_s+2Y\big),
\end{gather*}
bounded by $(900,4000),(2000,18000)$ in $\nu_{-24}$ units. For the remaining terms put $h_a=1037000010$, $X_u=u(2u+1)^2$, $H(t)=120\nu_4\lceil\sqrt{t^2(2t+1)}\rceil$. On coarse hops use the sum over the axis at $k=0$ and the Hilbert--Schmidt bound on the strip at $k=1$. With one endpoint at $k=2$ use the single-register charge bound. The respective costs in the same units are $78,43,86$, rounding up $12\delta\nu_{24}$ times
\[
 \begin{gathered}
 \nu_{11}(h_a+u),\quad H(h_a)+H(u),\\
 120\nu_4(h_a+u)+u(53000\cdot6\nu_{10}+X_u\nu_{-50}).
 \end{gathered}
\]
Each value of $k$ occurs in two of the six orders. Allowing two units for truncation gives $25107/3+2=8371$.

Continue from flat links until the source norm first reaches $A=8.6\nu_{-21}$. Use exponential weights with rate $1.4\nu_{-9}$ per cell, step radius $L=17\nu_8$ and collar $d=2(1037000010)+2+25\cdot6\nu_8$. Integrated rate $<72$ gives tails $6(1+d/L)^3\exp(78-1.4\nu_{-9}D)+4(\nu_{-245}+\nu_{-260})$ at distance $D$ beyond the collar. At $315\nu_9,440\nu_9$ these fit $\nu_{-153},\nu_{-221}$, with $d+315\nu_9+2(1037000010)+4<p$. The squared response even for complex variations is at most
\[
 \frac{144p^3(1+\nu_{-49})(A^2+26I_{153}+2\nu_{61}I_{221}+\nu_{-58})}
 {.499T\nu^3}
\]
with $I_j=4A\nu_{127}(\nu_{-j}+\nu_{-221})+\nu_{-900}$ for neighbors through $480\nu_9$ then $4\nu_{31}+2$. Its square root plus $\nu_{10}$ is below $364\nu_{58}$. The source cannot reach $A$ since its variation on radius $m=3\nu_{56}$ costs
$100\sqrt{72\mathcal V(m)}\nu_{127}\,1.506m t_\infty
(364\nu_{58}+\sqrt{24200/\nu^3}+\nu_{10}+2)+2\nu_{-50}<101\nu_{-24}$,
using the direct quadratic estimate before improving it. Indeed $(8371+101)\nu_{-24}<A$.

For the quadratic sources we can avoid the sampling cost by estimating the variance of a collective variation. Take $T=\nu_{27},\sigma=\nu_{-20}$ and partition each axis into intervals of length $4\nu_{34}$, merging a final short interval with its neighbor. First consider a real link variation of unit Euclidean norm supported in one such block. Restricting each insertion to radius $\nu_{31}$ gives a one-body tangent $B$ supported in a $\nu_{35}$ ball with $\|B\|_{\rm HS}<\nu_4$ by the sum over hops in Sec.~\ref{sec:patch-c}. Center $d\Gamma(B)$ on the ordinary trial state. Its coarse fermions are Gaussian, so only two creations survive on this state. Writing $U_\pm$ for the annihilation and creation blocks of the Bogoliubov transformation, their coefficient is $U_+^\dagger B U_-$. Both blocks are contractions. The two fermionic contractions bound the variance by $2\|B\|_{\rm HS}^2$.

Keep this centered observable fixed in passing to the joined vacuum. Return each bilinear by fermionic swaps in radius $\nu_{37}$, with absolute coefficient sum below $\nu_{115}$ and at most $13\nu_{35}$ operations of error $\nu_{-390}$ per bilinear. The centered square has norm below $\nu_{120}$. The nonempty amplitude $\nu_{-254}$ and the change in expectation of this square along the preceding path leave a variance bound $3\nu_9$. Thus the integrated commutator on real variations has block norm at most $(1+\sigma)3\nu_9$, also between neighboring blocks by positivity and Cauchy--Schwarz. Only for nonadjacent blocks do we estimate individual entries, with propagation within $\nu_{33}$ leaving $\nu_{-500}$ per pair. Counting at most 27 neighbors including the block itself, and doubling the square for complex variations, bounds the response by
\[
 \sqrt{\frac{2[27(1+\nu_{-20})3\nu_9+\nu_{442-500}]}
 {.499\nu_{27}\nu^3}}+\nu_{10}<21\nu_{57}.
\]

The exchange derivative has one-body Hilbert--Schmidt norm at most $\nu_7$ per unit variation, including the derivative of the taper. Its $A'A'$ block costs at most $\sqrt{121\nu_{14}/\nu}$ by the double commutator estimated below, and the $B'B'$ block cannot excite the pins. For the cross terms group insertions in cells of side $L=\nu_{31}$, again absorbing a final short interval. The enlarged cells contain at most $\nu_3(4L+4)^3$ spectator modes each and overlap at most 125 times. Apply the Hilbert--Schmidt estimate with spectator vectors as coefficients. Cauchy--Schwarz on the spectator modes and the anticommutation relations on the pin side bound each cross term by $\nu_7\sqrt{125\nu_3(4L+4)^3}$. Thus $\nu_{60}$ suffices for the exchange. Including both preparations and the restriction errors gives
\[
 2(364\nu_{58}+21\nu_{57}+2\nu_6)+\nu_{60}<834\nu_{58}=E .
\]
Since $2(a+\ell_T+4)<3p_c$, at most three centers per axis can contribute to any one cube of side $\ell_T$, giving multiplicity at most 27. With $\overline{\mathcal V(R+a)}\le30.01h^3$ for reset radius $R$, Cauchy gives $\tfrac1{10}FE\sqrt{72\cdot30.01h^3\cdot1.001\cdot27b/\xi_d}.$

\paragraph{Terms with defects on both sides.}
With defects on both sides we need a bound proportional to their probability. We replace each electric generator by a sum of small translations of the link, so that both defect factors can be estimated on the band. Keep both projections and $\psi$ to bound the derivative relative to $b$. Approximate $L_i$ on $\phi$ by $\eta\arcsin\sin(L_i/\eta)$, $\eta=.68F$, convolved with normalized $T_{27999}(\cos(t/2)/\cos(.045))^2$ (Chebyshev). Mass outside $.09$ is below $500\pi e^{-2\cdot27999\cdot.0445}$ by comparison to $.009$. Symmetry to $1.478\eta$ and moments beyond give error $3\nu_{-1375}$.

Translate both vectors together on $m$ links of one component independently and uniformly in $[-R,R]$, $R=j\rho$, $\rho=2\nu_{-481}$. Evaluate all coefficients on one sample at independent fair endpoints $\sigma_i R$. For harmonic $k$ shifting link $i$ by $\tau=kg_0^2/\eta$ restrict to the interval overlap and weight by
$(1-\sigma_i\tau/(2j\rho))/(1-|\tau|/(2j\rho))$.
This gives the endpoint the overlap mean $-\tau/2$. Returning by Haar invariance centers the selected shift, leaving the rest uniform on $[-2R,2R]$. Extend both translated vectors by zero outside the cube of shifts. In Fourier variables, pairing opposite harmonics gives a sine and an imaginary signed cosine multiplied by $x=|\tau|/(2R)$, both divided by $1-x$. Thus two real variations suffice, at cost $(1+x)/(1-x)$. Triangle wave moments $\pi/2,8,18000$ and $|\tau|/(2R)\le.65|k|/27999$ give weighted sum $<1.572$. Lagrange extrapolation to zero on $j^2$, $j=1,8,16,32,64,128,256$, cancels six powers and costs $<1.654/1.572$. For simultaneous variation bound $C_*$ at unit speed per link, multiply the two defect norms by $(\eta/10)[1.654C_*+E_7(m)]$. Put $Y=.1654\eta$. Centering and seven integrations by parts in squared width give $E_7(m)=10m\nu_{703}\rho^2+135\nu_{13}m^8\nu_{3471}\rho^{14}$.

The first error uses the variance $\le4R^2/3$ of the centered displacement. For any other displacement write $S\sqrt t$ with $S$ uniform on $[-2,2]$, $t=R^2$. Integration by parts gives
\[
 \frac{d^r}{dt^r}\mathbb E f(S\sqrt t)=
 \mathbb E\frac{(4-S^2)^r}{4^r r!} f^{(2r)}(S\sqrt t).
\]
The mean weight is at most $(2/3)^r$. The product rule therefore costs $(2m/3)^7$ at order seven. The interpolation remainder includes $\prod_j j^2/7!$, giving the second error since $(\pi/2)(2/3)^7\prod_j j^2/7!<135\nu_{13}$.
Including the original insertion, trial derivatives through $r=15$ cost $(r+1)^r$ times the largest product over compositions of $r$, with factor
$2\nu_{147}(300\nu_{180})^{i-1}+2\nu_{-1300}(300\nu_{303})^{i-1}+1$
at part $i$ by path insertion. Allow $\nu_{270}$ contacts on discarded insertions. For $t$ differentiated filter insertions multiply the largest product of two trial bounds and $t+1$ row derivatives by
$(3+t)^r2^t4\nu_4(2t+1)!\,\nu_{47(t+1)}$,
for label assignments. Use row sums $\nu_{-35},\nu_{152},\nu_{352}$ through second order. Then commute differentiated trial generators through the remaining row with $2\binom ri$ per split at $i$ and $\nu_{10}$ for assignment. Integration and summation over $t\le r$ give $\nu_{225r}$. Final products cost $64\nu_{11}[20000(r+1)]^r$, giving the stated powers at $3,15$.

We give the resulting energy coefficients in units of $\nu_{-9}$ times $b_*$ or $b-b_*$ on the respective pairs. On cubes of side $l=5\nu_{138}$ the widths $d+23\nu_{136},14\nu_{138}+100$ with $d=10.1\nu_{138}$ give multiplicities $216,343$ by $\lceil(l+2s+2\ell_T+10)/l\rceil^3$ at radius $s$. With $M=144\cdot216\cdot3Y/\xi_d$ the kinetic contribution divided by $b$ is
$M(2.27/\nu)(l+d+\nu_{137})^3(225\nu_{-159}+\nu_{-1696})<4583\nu_{-9}$.
Reverse the evolution on the pin and sum squares before counting centers. With $C=\mathcal V(2\nu_{60}+2)$ the angular interior, pin and boundary contributions per $(l+d+16\nu_{60}+4)^3$ are bounded by
$1.01[46C+14\nu_{-111}\sqrt{2.01Cd^3}+2\nu_{-73}\sqrt{109Cd^2\nu_{60}}]$.
For the quadratic terms group insertions whose supports lie inside a receiving cube of side $d$. Take support radius $A_q=\nu_{60}$ and grid spacing $B_q=5A_q$. There are at most $2(d/B_q)^3$ interior groups. The six faces give at most $F_q=6(6A_q+8)(d+4A_q+4)^2$ insertions crossing the boundary. At time zero group the outputs by one excited site within radius $2\nu_{31}$ of each insertion. Comparing to stationary evolution through $6\nu_{50}$ as below, the column out of the pins for one group, divided by $B_q^3$, costs at most
\[
 \begin{gathered}
 4\sqrt{\mathcal V(2\nu_{31})/B_q^3}+2\nu_{-533}
 \\
 {}+6\nu_{50}[8\nu_{-508}(d+4A_q+4)^3+\nu_{-830}]+\nu_{-835}
 <\nu_{-38}.
 \end{gathered}
\]
For crossing insertions use individual supports, with at most $C$ marks at a given input defect and $2C$ at two separated output defects. Combining the diagonal estimates with Cauchy--Schwarz on interior groups and crossing marks bounds the quadratic sum by
\[
 \begin{aligned}
 &1024\cdot512(l+d+4A_q+4)^3 \\
 &\qquad{}\times[2B_q^3+\nu_{-38}\sqrt{2d^3B_q^3}
             +C+\sqrt{2F_q C}]+\nu_{30}\\
 &\quad <1.04\nu_{685}.
 \end{aligned}
\]

For the angular terms with an extra time moment we can improve the overlap estimate. Through time $4\nu_{47}$ six commutators cost $(32\nu_{47}\mathcal V(18\nu_{52})\nu_{-251})^6<\nu_{-235}$. Radius $2\nu_{53}$ reduces the square-root overlap factor to $33\nu_{-12}$ of its former value including the time tail. Apply this factor only to the angular sum apart from the additive $\nu_{30}$, which fits in the rounding. With $7.20M \nu_{-508}/\nu^2$ the angular and quadratic factors $\nu_{127},15\nu_{37}$ on sums $1.832\nu_{607}\cdot33\nu_{-12},1.04\nu_{685}$ cost $1220,315$ in $\nu_{-9}$ units. Allow $6200$ including the trial terms.

On $A'C'$ the terms reaching radius $a'=1.01\nu_{146}$ have a larger multiplicity. To see their cost put $n_l=l^3$. In the exchange derivative insert nested pin projections on cubes of sides $\nu_{101},\nu_{118},\nu_{130}$. For a cube of side $s$ put $m=s^3$, $A=5\nu_{61}$, $B_0=\nu_{63}$, $C_0=\mathcal V(A+\nu_{60}+2)$, $Y_0=(d+3\nu_{136})^3$. The error in omitting the last conjugation, for the sum of $m$ unit probes divided by $m$, is bounded by
\begin{align*}
 \beta_s&=\frac{2\cdot2.27\nu_{-508}}{\nu m}(J_s+2\nu_{30})+\nu_{-530},\\
 J_s&=1024\cdot512Y_0\big[2B_0^3+\nu_{-36}\sqrt{2mB_0^3}\\
 &\hspace{20mm}{}+C_0+\sqrt{2C_0 m\nu_{-73}}\big].
\end{align*}
Indeed reverse the commutator onto the probes through $T'=8\nu_{52}$. Duhamel back to stationary evolution costs a factor $1+4T'\nu_{441}\nu_{-508}<2$. Group probes whose radius-$A$ supports lie in a receiving cube on a $B_0$ grid. The column out of the pins for a group, divided by $B_0^3$, costs
\[
 \begin{gathered}
 2\sqrt{\mathcal V(2\nu_{32})/B_0^3}+2\nu_{-533}
  \\
 {}+T'[8\nu_{-508}(d+4A+4)^3+\nu_{-830}]+\nu_{-835}<\nu_{-36}
 \end{gathered}
\]
by grouping the initial outputs on one excited site and using stationarity. This gives the first two terms of $J_s$ by the diagonal bound and Cauchy on $\le2m/B_0^3$ groups. A given probe crosses at most $6(2A+4)(d+2\nu_{60}+2A+4)^2<Y_0\nu_{-73}$ receivers. For crossing probes use individual supports, with at most $C_0$ marks at an input defect and $2C_0$ at a pair of separated output defects. Cauchy over receivers gives the last two terms. We allowed both placements, all diameter classes and the first filter moment. Including the single exchange norm, $100\nu_{40}\beta_s<.1\nu_{-k}$ for $k=90,115,133$ respectively. Nested nonempty projections satisfy $P_{\rm large}P_{\rm small}=P_{\rm small}$, so each new difference costs the preceding error, summed over the children. On the larger support the two preparation columns cost $\nu_{65}$ each and the exchange $4\nu_{60}$ per square root of the number of marks. For the filter remainder the undifferentiated tail and one further time moment cost $<\nu_{272}$, using $\nu_{-35}+\nu_{-1000}$ on the first bound and $16\nu_{-87}$ times the next moment ($7.20/\nu^2,82/\nu^3$ in place of $2.27/\nu,7.20/\nu^2$). Thus before the common-grid subtractions we allow
\begin{align*}
 B_l={}&10\big[6\nu_{272}+(2\nu_{65}+4\nu_{60})\lceil\sqrt{n_l}\rceil\\
 &\quad+12(.1 n_l\nu_{-133}+10(l/\nu_{101})^3)\big]+\nu_{280}.
\end{align*}
Here $\nu_{280}$ covers $E_7(n_l)$, and the smallest cubes bound the number of additive remainders. Counting the enlarged balls gives
$20Y B_l\,1.001\cdot72[2+2(a'+\ell_T+4)/l]^3/\xi_d<3570\nu_{-9}$.

For the three subtractions keep the same pins on the entire cube, $m=p_c^3$. Between nonempty input and pin output use the two centered preparation columns and the exchange, retaining the conjugation by $U_1$ on the second preparation. For each Lie algebra component and link direction the variation has norm at most $\sqrt m$, so we may use the common bound $P=11148\nu_{60}>E$ per $\sqrt m$. Allowing a separate interpolation error for each map gives $(P\lceil\sqrt m\rceil+3E_7(m))/\lfloor\sqrt m\rfloor$. Writing this quotient as $Q_c$, Cauchy--Schwarz on the cubes gives
\[
 YQ_c\sqrt{\frac{72[2p_c+4(2H_c+1)]^3}{\nu}}
 \sqrt{\frac{1.001\cdot72\cdot27}{\xi_d}},
\]
using $a_J>\nu$ on the reset side and the count of nonempty cubes on the other. This costs $315$ in $\nu_{-9}$ units. For the hopping mismatch use the one-particle bound $\nu_{17}t_\infty$ derived below. On a child of side $s$ the symmetrized row restriction has rank at most $2s^3\nu_4$, giving trace norm at most $2s^3\nu_{21}t_\infty$ and squared Hilbert--Schmidt norm at most $2s^3\nu_{38}t_\infty^2$. Subdivide from $\nu_{146}$ through $5\nu_{137},\nu_{122},\nu_{94}$. For child and parent sides $s,t$ sum
$(t/s)^3(4\nu_{45}\sqrt{2s^3\nu_{38}}+12s^3\nu_{21-k})$
with $k=155,132,90$ by Cauchy on pins. Here the shorter quadratic probes give $1000\beta_s<\nu_{-k}$ using $J_s=130Y_0\sqrt{2\mathcal V(5\nu_{60}+2)s^3}$ in the same commutator estimate. One can count all marks individually as for crossing probes above, with the common receiving pin before summing the orthogonal output classes. Add $16\nu_{303}$ for finest scale and multiply by $1260t_\infty/\xi_d$, giving $1072$. Count $6200$ on each pair with an extra fraction $.002$ on $A'C'$. Charge $3570+315+1072$ there and $1000$ on each pair for nested subdivisions, all in $\nu_{-9}$ units. Their sum is below $.000025$.

\paragraph{Completing the comparison.}
The exchange uses the comparison hopping, whereas the physical Hamiltonian uses the original hopping. For the curvature subdivision above we sharpen the one-particle bound of Sec.~\ref{sec:patch-c} on their difference to $\nu_{17}t_\infty$, apart from the finite hopping errors. Dividing the switch series (denominator $\ge.27$, numerator coefficients $\le(2j/e)^j$, $.55$ at $j=1$) bounds Taylor coefficients one through four by $2.04,12.2,98,835$. Thus pure coordinate derivatives through third order cost $10,200,13000$ for $Q_0$ and $1,80,2\nu_4$ for $H$. On $|z-1|=.2$ differentiate $(Q_0-z)B=H-\Theta(z)$ using the inverse bound $2.1$ for $|k|\ge.7$ and the logarithmic divided difference at smaller momenta. This gives $\|B\|\le10$ and derivative bounds $220,14000,2\nu_6$. Parseval gives $S_1(Q_0)<7\nu_5$, $S_2(Q_0)<2\nu_8$ (fourth derivative $\le700000$) and $S_1(B)<1.1\nu_8$. In the rotated frame the completed links are within $\nu_{-198}$ of identity, so $\|\mathcal L(B)\|<11$. Reordering and the Gram estimate give $\|Q-\mathcal L(Q_0)\|\le\nu_{13}t_\infty$. Thus replacing $\mathcal L(Q_0B)$ by $Q\mathcal L(B)$ costs at most $3\nu_{14}t_\infty$. Sum the series as in Sec.~\ref{sec:patch-c} with ratio $5/32$ on each leg.

Symmetrize hopping row restrictions to $\nu_{146}$ cubes. Squared Hilbert--Schmidt norms sum to at most the full square at rank $\le \nu_{495}$. Pin columns cost $2+\sqrt{121/(2\nu)}<\nu_{23}$ times this norm by gap and double commutator. For $d\Gamma(B)$ the quadratic terms cost $120\|B\|_{\rm HS}^2$ by trace duality. On bonds the second bracket inserts $B^2$. Rank-one decomposition and anticommutation off overlapping supports add coefficient $\le144\mathcal V(1037000010)8896\nu_{-41}<1$. A $260^3$ cover by radius-$h$ cubes with $7^3$ incidences bounds summed nonempty probabilities by $\nu_{58}b$.

Let $m_z$ count endpoints at radius $s$ whose paths from $z$ hit one link. Then $\sum m_z=s(s+1)(2s+1)^2$, $\sum m_z^2\le4s^7$ averaged over orders by axial summation for $s\ge110$. Each hit costs $24.1q_b$. Core and exterior give $28\nu_{276}$ at order two including hopping. For the derivative of the assigned columns vary only the specified link. Sum the assignments on the support of the differentiated source before applying the filter. In the interior the assignment fractions for each nonempty pattern sum to one. Three filter moments bound centered $K_i,\partial_iK_i$ by $z=\nu_{174}$ and $B=\nu_{368}$. For the two preparations $W_A,W_B$ on $A'C',B'C'$ write $D=W^\dagger\partial_i W$. Then
\[
 K_i=-D_A+W_A^\dagger(\partial_i\mathcal R_1)\mathcal R_1^\dagger W_A
 +U_1D_BU_1^\dagger .
\]
Stationarity bounds the components of $D$ and $\partial_iD$ taking each reference state into its complement by $w'=\nu_{84}$ and $(28\nu_{276}+4\nu_{135}w')/\nu+2zw'+1<\nu_{323}$, respectively. The last term acts on $B'C'$ pins after undoing $U_1$ on $\zeta$ or $U_1L_i\phi$. After swapping, use the defect count on $\psi$. Treat exchange derivatives and the commutator $[K_i,U_1D_BU_1^\dagger]$ separately.

Put $a'=1.01\nu_{146}$, $C'=100\mathcal V(a'+\ell_T+4)/\xi_d$, $N=72\mathcal V(2.1h)$. Averaged nonempty probabilities sum to $\le C'b$ since the boundary contributes only $.04$ of the eight-cube bound. With interior defects on both sides, $\partial_iK_i$ contributes no real part. For $b\ge r^2$, $r=138\nu_{-33}$, second derivative and shift errors in units $b/6000$ are below
\begin{align*}
 12000\nu_{-848}\big[&3\nu_{323}\sqrt{NC'}/(20r)+40000z^2 C'\\
 &+6(2a'+10)BC'/(20h)+\nu_5N(w'/r)^2\big]\\
 &+\nu_{-15}<.011 .
\end{align*}
Use Cauchy on pin components and Haar invariance with shift moment $20g_0^2$. In these units the mixed term costs at most $12000(2\nu_{52}\sqrt{\nu_{495}}\nu_{-338}+2\nu_{-60})/r<.00055$. The absolute errors, including $\nu_{-74}$ for spectator transport, cost $<4\nu_{-9}$. Substituting the preceding bounds into the signed comparison, with the perpendicular and mixed terms doubled, gives for $b\ge r^2$
\[
 \begin{gathered}
 0\le\frac{6000\mathcal S}{b}\le
 -1+\underbrace{.572}_{\rm perpendicular}
 +\underbrace{.00055}_{\rm mixed}
 \\
 {}+\underbrace{.011}_{\rm derivatives\ and\ shifts}
 +4\nu_{-9}<0 .
 \end{gathered}
\]
Hence $b<r^2$. Each block fits inside radius $h$ and $a_J>\nu$. Thus $\|qU_1\phi\|^2\le b_*/\nu+\nu_{-10000}<(1.45\nu_{-9})^2$.

\paragraph{Local operators agreeing on the band.}
The preceding bound holds on a slightly wider band than we need to rotate. A sharp energy projection gives no control of support. We use the energy margin to construct a local extension that agrees exactly on the target band.

Let $\mathcal H$ be the unrestricted link and matter space, $\mathcal H_{\rm aux}$ the $B'C'$ space and $\mathcal I_z$ the set of column labels in block $z$. For $P_1=\Pi_{\le.9975\gamma}$ the column
\[
 \begin{gathered}
 A:\mathcal H\longrightarrow\mathcal H\otimes\mathcal H_{\rm aux}
          \otimes\ell^2(\mathcal I_z),\\
 A\psi=\big(U_1^\dagger q_a U_1(\psi\otimes o_{\rm aux})\big)_a
 \end{gathered}
\]
obeys $\|AP_1\|\le1.45\nu_{-9}$. Now $K=aH-E_0$ on the input and $K_o=K\otimes1$ on the output. Counting $<\nu_{522}$ entries and commuting $K$ through the column gives $\|A\|\le\nu_{261}$, $\|K_oAP_1\|\le\nu_{500000}$. Average outside the neighborhoods of the block of radii $\nu_{156}l^8$ before appending pins, error $e^{-270000l}$ (retain power seven for $l<4$). On shells $l\ge2$ take first and second ordered differences at step $e^{-50000(l-1)}$. Third derivatives cost $\nu_{39000}$ by Sec.~\ref{sec:patch-c} and the cutoff, allowing $\nu_{522}l^{24}$ links and centers per shell by Eq.~\eqref{eq:band-rough}.

We first separate transfers of different energies, so that the large singular values can be removed without a sharp cutoff on the state. For a filter $f$ write $f(A)$ for the integral of $e^{itK_o}Ae^{-itK}$ against the Fourier kernel of $f$. On input operators use $K$ on both sides. The column intertwines gauge transformations, with the joint action on the output and trivial action on the labels. Both evolutions preserve this property. Thus every Gram operator on the input commutes with the gauge action even though the original variables alone may carry charge on the output. Between energy eigenstates the filter multiplies each matrix element by $f(E_{\rm out}-E_{\rm in})$, also for unbounded $K$ by the spectral theorem (cf.~Ref.~\cite{BDN}, Appendix~B). Let $\kappa_{D,a'}$ be the convolution of centered probability boxes of widths $Da'/l^2$, $l\ge1$. With $I_d$ the centered indicator of length $d$, $G_D=I_{102D}*I_{98D}*\kappa_{D,.1}/(98D)$ equals one through $D$, zero beyond $101D$. The absolute kernel integral is $\le\sqrt{102/98}$ by Parseval and below $q_*=1.025$ even weighted by $e^{.8\sqrt{\beta|t|}}$ for $\beta\le.0003\gamma$, $D\ge \nu_{1000000}$ (first $\lfloor.1\sqrt{D|t|}\rfloor$ sinc factors $\le.2$).

Take successive differences $A_1$ of $G_{\Omega_h}(A)$ from zero, $\Omega_h=2^h\nu_{1000000}$, $h\ge0$. For $h>0$, $\|A_1P_1\|\le6.15\nu_{500000}/\Omega_h$ since $|K_o|\ge\Omega_h/3$ on its image. Thus the sum recovers $A$ on $P_1$ with first term $\le1.4501\nu_{-9}$. To suppress large singular values in each layer take $z_i=q_*^{i-1}z_1$, $z_1=9.98\ln10$ at $h=0$ and $40\ln10+h\ln2$ otherwise. Use
$\beta_i/\gamma=\max(.0003/i^2,.000006/u_i^2)$,
$u_i=\max(4,.45(2.30\cdot9.98q_*^{i-1})^{1/3})$.
For $P_{i+1}$ lower the cutoff of $P_i$ by $4\beta_i$. From $i=181$ bound the maximum by the sum, using $\sum_{i\ge181}i^{-2}\le1/180$ and a geometric series of ratio $q_*^{-2/3}$ for the second term. The total loss is below $.002398\gamma$. At $D=101^i\Omega_h$ retain $B_i$ and iterate on $A_{i+1}$ defined by
\begin{align*}
 T&={\bf1}_{[-3D,0]}*\kappa_{\beta_i,1.1},\quad Y=T(A_i^\dagger A_i),\\
 Z&=c_iY,\quad R=(1+Z)^{-1},\quad B_i=G_D(A_iR),\\
 A_{i+1}&=G_D(A_i R Z)=A_i-B_i .
\end{align*}
Inductively $A_i$ transfers at most $D=101^i\Omega_h$. The first filter gives this at $i=1$, and $G_D$ acts as identity on $A_i$ and confines both new columns to transfers $\le101D$. The same induction holds when both evolutions are recomputed on a truncated neighborhood. Hence the Gram operator transfers at most $2D$, so $T(\omega)+T(-\omega)=1$ on transfers of its Gram operator and $Y+Y^\dagger=A_i^\dagger A_i$. Thus $\|R\|\le1$, $c_i\|A_iR\|^2\le1/2$ by completing a square.

If $\|A_iP_i\|\le U$, $P=P_i$, then $\|PYP\|\le C_iU^2$, $C_i=.5+(1.501+.5\ln(970i^2))/\pi$. Here $P$ is a physical spectral projection. Both energies in the compression lie in $[0,\gamma]$ and gauge equivariance prevents excursions from the physical space in powers of $Y$. On $P$ periodize the smoothed step on $[-\gamma,0]$ with period $2\gamma$. Odd harmonics cost $\min(1,1939i^2/|k|)/(\pi|k|)$ by the first box. Subtract $U^2P/2$ on nonzero harmonics (zero coefficient sum), halving the norm bound. Integrate on intervals centered at odd integers.

For $h=0$, $i\le10$ take $c_i=1/(8M_i^2)$ with $10^{13}M_i$ successively $14501,4053,1275,429,152,56,22,9,4,2$. Then $\|B_i\|\le2.05M_i$. On $P_{i+1}$ powers through four equal compressed powers since $Z$ raises energy by $<.905\beta_i$. For $X=PZP$, the cubic in $RZ=Z-Z^2+Z^3-RZ^4$ thus acts as $X(1+X^3)(1+X)^{-1}$ there. Keep the full inverse on the remainder. With $\rho=C_i/8$ the next bound is
$M_i[q_*\rho(1+\rho^3)+2.05\rho^4]$, fitting the next entry then $e^{-z_{11}}$. Otherwise take $U=e^{-z_i}$, $c_i=U^{-2\alpha}$, $\alpha=.918$, giving $\|B_i\|\le.73U^\alpha$ and $\|A_{i+1}P_{i+1}\|\le.73C_iU^{2-\alpha}\le e^{-z_{i+1}}$ (use the tangent of $\ln i$ at eight). Thus $\sum B_i$ over all layers agrees with $A$ through $.995\gamma$ and converges in norm with tail $<33408\nu_{-16}$ beyond the ten entries.

\paragraph{Locality in the presence of unbounded electric fields.}
To localize the time integrals, bound commutators of truncated column entries with matter contractions on a site or radius-$r$ ball, $r=246\nu_{24}$, a fundamental link or its electric generator. Weight by $1,w=32\nu_{-27},\nu_{-420}/g_0^2,\nu_{-420}$ and by $e^{d/\lambda}$, $\lambda=3.2\nu_{28}$, $d$ distance to initial support enlarged by $r+4$. The initial maximum is below $\nu_{13001}$. For the matter commutators delete incident terms and integrate as in the proof of Lemma~3.2 of Ref.~\cite{NSY}. We treat the unbounded link generators separately below. Averaging over ball unitaries leaves link factors. For $S=8896\nu_{-41}$ and hopping sum $z=14\nu_{10}$ matter rates total
$32[\mathcal V(r)S/w+z+\mathcal V(2r)S+\mathcal V(r)zw]$
counting endpoints twice and absorbing $2s/\lambda\le.22\sqrt{s/\nu_9}$ in the tail beyond $\nu_{27}$.

In backward evolution the link weight cancels $g_0^{-2}$ in the force. In $\dot U_t=-ig_0^2 L_t U_t$, $L$ is linear in electric fields plus a constant by $UE_aU^\dagger=E_a-t_a$, so the homogeneous part of the commutator equation has propagator $U_t U_s^\dagger$. Only $[L_t,\cdot]$ enters the source. These identities hold on the electric form domain, preserved because the change of each electric generator is the integral of a bounded force at fixed volume. Mixed rates cost $\le \nu_{818}g_0^2+\nu_{-22}+\nu_{656}g_0^2$ by marking up to twice among $<\nu_{258}$ link factors per term (paths both ways at radius $3\nu_{26}$, tensor degree $\nu_9 q_b$ per site) with incident sum $<\nu_{100}$ and factors $\nu_{40}$ with $1/w$, $\nu_8$ without. Including plaquettes gives growth rate $<.18c\,\nu_{66}$, $c=62204$. For $|t|\le4.86\nu_{61}p^8/c$, truncate at first-test order $p\ge4$ and delete interactions beyond another $5.68\nu_{155}p^8$ cells, error $\nu_{3000}e^{-270000p}$ at radius $5.9\nu_{155}p^8$. Half the distance exponent pays growth, half sums exterior cells.

\paragraph{Localizing the filtered columns.}
The filters involve successively longer times. We balance the resulting growth of the support against the decrease of the column norm. We recompute $B_i$ on successive neighborhoods with exterior pins, which cancel in Gram products. Use $p=p_1+l-1$, $l\ge1$, $p_1=\lceil\max(4,.45z_i^{1/3},.00036z_i)\rceil$.
Weight time translates in supremum norm by $e^{-.8\sqrt{\beta_i|t|}}<e^{-5200p^3}$ beyond cutoff. At step $a'\le i$ the weighted kernel cost of $T$ is $<\nu_{10}(1+a'+h)$ by integrating $150\min(D,1/|t|)e^{-.1v'}$, $v'=\sqrt{\beta_{a'}|t|}$, from the first $\lfloor v'/2\rfloor$ sinc factors. Since $\|A_{a'}\|\le \nu_{263}$ by telescoping,
$\Delta(AR)=(\Delta A)R'-ARc_{a'}(\Delta Y)R'$
and $c_{a'}\|AR\|\le e^{z_{a'}}$ control the inverse difference, where primes denote the restricted calculation and $\Delta$ means full minus restricted. In the weighted supremum norm the Gram difference costs $2\nu_{263}\|\Delta A\|$ since each undifferenced factor is uniformly bounded. The reciprocal weight is submultiplicative under time addition in the kernel estimate. Thus the Gram filter, inverse and output filter together multiply the error at step $a'$ by at most $\nu_{278+.31a'+.001h}e^{z_{a'}}$. Including the initial comparison gives total log amplification at most
$(4000+278i+.155i(i+1)+.001ih)\ln10+41z_i\le160000+85z_i$
(check through 600 then use $(601/600)^2<q_*$). Thus errors are below $e^{-10000-5z_i-20000(l-1)}$.

Let $B^{(l)}$ be the local approximants for a given layer and step, $B^{(0)}=0$, with nested supports $D_l$. Form $\Delta_l=B^{(l)}-B^{(l-1)}$ on $D_l$ by appending pins on the extra sites of the smaller output and identities on the extra original variables. The extension to arbitrary auxiliary inputs is
\[
 \widehat B=\sum_{h,i,l}
  \big[\Delta_l(1\otimes\langle o_{\rm aux}|_{D_l})\big]\otimes1_{D_l^c}.
\]
The pin bra has norm one and acts on precisely the auxiliary variables of the difference. Thus the sum telescopes on pinned inputs and preserves each local norm bound. For the plaquettes $p_j$ in coordinate order, let $P_1^{(z)}$ be the block pin failure and $P_{j+1}^{(z)}={\bf1}_{q_{p_j}\ge t_\infty}$. For $F_a=P_a^{(z)}\prod_{b<a}(1-P_b^{(z)})$ define
\[
 b_z=\sum_a F_a U_1\widehat B_a U_1^\dagger .
\]
The row $(F_a)_a$ is contractive by orthogonality. As $F_aq_a=F_a$ and $\sum F_a=\Pi_z$, we have $b_z\zeta=\Pi_z\zeta$ for $\zeta=U_1(\psi\otimes o_{\rm aux})$, $\psi\in\operatorname{ran}\Pi$.

\paragraph{Canceling failures on the enlarged system.}
Averaging independent phases on the failed blocks would project onto the common kernel, losing unitarity. Instead we average the generators of small rotations. This cancels failures to first order and leaves a unitary transformation that we can iterate. With $P=\Pi_z$, $b=b_z$ put $d=Pb(1-P)+PbPb$. Since $d\zeta=P\zeta$, $T_z=(P-d)^\dagger(P-d)$ annihilates $\zeta$. For independent fair $\alpha_z=\pm\pi/2$ set
$A_\alpha=i\sum\alpha_z\Pi_z$, $B_\alpha=i\sum\alpha_zT_z$,
$W(t)=e^{tA_\alpha}e^{-tB_\alpha}$, $W=W(1)$.
The phases satisfy $\mathbb E e^{A_\alpha}=\prod_z(1-\Pi_z)$. Set $U=\exp\mathbb E\int_0^1\dot W(t)W(t)^\dagger dt$, where $\dot W W^\dagger=e^{tA_\alpha}(A_\alpha-B_\alpha)e^{-tA_\alpha}$. Since $W\zeta=e^{A_\alpha}\zeta$, $PW\zeta=PC(b)W\zeta$ with $C(b)=e^{A_\alpha}be^{-A_\alpha}$, and $\bar b=\mathbb E C(b)$ commutes with $P$. On $U\zeta$ replace $P$ by
\begin{align*}
 U\big[&U^\dagger P U-\mathbb E W^\dagger P W\\
 &+\mathbb E(W^\dagger PC(b)W-PC(b))+\bar b b\big]U^\dagger .
\end{align*}
Matching generators cancels the first line to linear order. The second starts at quadratic order since $C(b)$ is already linear. Iterate on $U\zeta$ to reach the common kernel.

\paragraph{Removing the auxiliary copies.}
Conjugating the limiting rotation back by $U_j$ gives $V_j$, which can entangle matter with the copies. We therefore compress its generator to the auxiliary pins. We test the resulting physical rotation with fresh copies and a slightly wider patch. Every gauge or translation conjugate $V_g$ maps pinned stage inputs into $\mathcal Y_{j+1}$ by symmetry, leaving old spectators free. Thus the \emph{fixed} test $O=U_{j+1}^\dagger P U_{j+1}$ on fresh pins kills every output.

Average over the compact group generated by gauge transformations and translations including the fermion boundary signs. Let $\iota_o$ append the old pins, $E_o(X)=\iota_o^\dagger X\iota_o$ and $G_g=\int_0^1\dot V_g(t)V_g(t)^\dagger dt$ on the concatenated path. Put $U_{\rm phys}=\exp\mathbb E_g E_o(G_g)$ using weak averages. Since $O$ ignores old pins, $E_o[O,G_g]=[O,E_o(G_g)]$. Thus $U_{\rm phys}^\dagger O U_{\rm phys}-\mathbb E_g E_o(V_g^\dagger O V_g)$ starts at second order and its subtracted term kills every stage input with fresh pins. Conjugate this difference by $U_{j+1}U_{\rm phys}$ for the next $b_z$. Averaging makes $U_{\rm phys}$ commute with gauge transformations and translations, preserving these symmetries at the next stage.

\paragraph{Locality under successive rotations.}
Convergence requires control of spatial spread. Weight even terms by $e^{kG(d)}$, $d$ the block diameter including anchor, $G(d)=\min(d,R^{7/8}d^{1/8})$, $R=4\nu_6$. Assign each term to an anchor $z$, including that block in the diameter. For an explicit decomposition $D(t)=\sum_{z,S}G_{z,S}(t)$ into terms on sets of blocks $S$ the strength is
\[
 \eta=\int dt\,\sup_z\sum_S e^{kG(\operatorname{diam}(S\cup\{z\}))}\|G_{z,S}(t)\|.
\]
Use the displayed decompositions into local differences, products and commutators, with integrals counted in absolute norm. For a commutator keep the input anchor and sum the generator anchors that meet its support. Decrease $k$ from $.01$ by steps $\sigma=.0000089$ with floor $k_0=.001$. With $F_a(t)=2\int_R^\infty x^ae^{-tG(x)}dx$ set
$I(t)=1+26(2/t^3+2/t^2+1/t+F_2(t))$,
$A=2(4R+1)^3+1+216[64\cdot6!(2/k_0)^7+F_6(k_0/2)]$,
$B=2+\nu_7(1+1/k_0)F_4(\sigma)$ and
$C=\nu_{33}[2+(1+2/k_0)/R]^9F_9(\sigma)$.
Counting $\le26m^2$ anchors at distance $m>0$ bounds the sum meeting a block by $I(t)\eta$ at $k-t$. Commutators cost $D\eta$ per decrease, $D=2I(\sigma)$.

For $A\eta<.1$ conjugation by the evolution costs $B+C\eta$ on one decrease, hence $1+D\eta(B+C\eta)$ on two by integrating one commutator. Truncate at diameter $L=\max(d,R)$. For $d\le R$, step $p$ must meet one of $p$ earlier supports, so at most $p(4R+1)^3$ anchors enter. Time ordering cancels the factorial, bounding the series by two. For $L\ge R$ chains reaching distance $m$ give layers costing $100(2d+1)^3e^{-\mu m}$, $\mu=(k/2)(R/L)^{7/8}$. Weighting steps of diameter $l$ by $e^{\mu l}$ leaves the sum including support size $\le\eta\sum_l(2l+1)^6e^{-k_0G(l)/2}\le A\eta$. Indeed, iterating the commutator bound with disjoint terms generating isometries requires a chain of total length at least $m$ to escape the neighborhood. At $d=L>R$, $G'(d)=(R/d)^{7/8}/8$, so growth to diameter $d+2m$ costs $e^{\mu m/2}$. Summing the remaining geometric series with $e^{-\sigma G(d)}$ gives $B$. Differencing cutoffs inserts a diameter-$L$ commutator between truncated evolutions. Group layers in steps $b'=\lceil1/\mu\rceil$. At layers $m,l$ the diameter is at most $d+L+2b'(m+l)$. The generator pays $kG(L)$, leaving the rate loss $\sigma G(L)$ and growth at most $\mu b'(m+l)/2$ in the exponent by the tangent at $L$. Both support sizes and the number of meeting anchors are bounded by $[5(1+L+mb')]^3$. Thus the cost is $\nu_{22}\eta(1+L+mb')^9 e^{-(m+l)/2-\sigma G(L)}$, summing to $C\eta$ since $1+L+mb'\le[2+(1+2/k_0)/R]L(1+m)$ and the exponential sum with $(1+m)^9$ is below $\nu_{11}$.

Test conjugation costs $2\nu_{.25r}$ per decrease, $r=0$ initially and $r=j-7$ from stage seven at $k\le.002\cdot2^{-r}$, $\sigma=.000025\cdot2^{-r}$. Indeed $kG(2\lceil R_j(t)/\ell\rceil)\le.48$ at $t=1$, $\le.48+Ut$ generally, $U=4600$ initially then $1200$ (check $t<14,j\le60$, then use $\lceil t/14\rceil\le t/7$ from 14, $(63/62)^{13}<2$). Telescope from $t_*=1+\lfloor\ln(1+d)/25000\rfloor$. Differences sum below $.01$ by the error $\nu_{1300}(1+d)^3e^{-100000t}$. For $t_*>1$ use $G(d)>\nu_{200}$ through $r=400$, then $Ut_*\le.77\ln(1+G(d))$ against the rate loss.

\paragraph{The first six stages.}
At first the smallness gained by squaring the failure amplitude must pay for the number of overlapping blocks. We keep track of the order in the initial amplitude for six stages, after which a simpler bound suffices. The initial replacements require sharper overlap counts. Measure widths in units of $\ell$ cells, allowing real endpoints. Group terms into translated families with common bounds and relative support at every anchor. A translation by $t$ cells shifts anchors by $\lfloor t/\ell\rfloor$ blocks, leaving the same fractional offset throughout the family. For two intervals of widths $u,v$ the allowed relative displacements for contact lie in their difference interval of length $u+v$. A shifted integer grid has at most $\lfloor u+v\rfloor+1$ points there. Take the product over axes, using intersecting lifts across seams. The sum over all anchors averaged over translations instead costs at most $u+v+1/\ell$ per axis, since each of $n/\ell$ anchors admits at most $\ell(u+v)+1$ of the $n$ shifts. All later contacts, even with the same translation, use uniform bounds.

Assign additive degree $p$ with weight $\theta^p$, $\theta=2.405$. Keep first approximations at test order one with added width $wp_1^8$ in blocks before testing, $w=1.18001\nu_{-5}$. For $p_1=4$, $5\le p_1\le8$, $p_1=9$ use degrees $1,246,3100$ and widths $1.79,228,512$, respectively. The first weighted bound is $1.001\theta(2.05\sum M_i+33408\nu_{-16})<1.07\nu_{-8}$, the rest $<\nu_{-141}$. Omissions cost $\nu_{-2800}$ in spatial weight after one decrease. Reserve $.1z_i$ for summation. For $p_1\ge10$,
$.818z_i-.03-\min(.01wp_1^8,1800p_1)>2820\ln10$
by substitution through 55 then linear comparison. Difference weight increments cost $<10$ initially if $z_i<5000$, otherwise $\le14400$ paid by $(5-\alpha)z_i$, then $\le14400$ per step.

Truncate above degree $N=8191$, merging degrees $145$ through $N$ in bin 145 (use $N$ for widths). Signed generators and phase inputs have widths $\le7p+c'$, tests $\le d'$, $(c',d')=(-3.65,1.01)$. For physical comparisons use $(-3.55,1.10)$ then $(-3.30,1.35)$ at stage six. The centered width-$1.79$ support meets at most three blocks per axis. Including the plaquette fringe, the phase-conjugated width is $3.01$. In a signed double commutator the two generators and the test give offset $-3.65-3.65+1.01=-6.29$. Including products, signed outputs fit $7p-5.67$, leaving $2.02$ for phases on the next input. Each test adds $\le.061$ ($.00001$ initially, $.342$ finally), giving offset $-6$ or $-5.25$ for the physical double commutator.

For total width $7(p+q)+c''$ bound commutator factors $L_{c''}(p,q)$ by twice the minimum of $(7(p+q)+\lfloor c''\rfloor+1)^3,\quad P(K^3+H),\quad (7N+1)^3 .$
Use $P=\max(p,q)$, $m=\min(p,q)$,
$K=1+\lfloor4.20+2.22(j-1)+{\bf1}_{j=6}+a_m\rfloor$,
$a_0=1.40$, $a_m=7m-1.90$ otherwise. Set $H=K^3$, increasing it for $P\ge145$ to the maximum with $\lceil(228+K)^3/246\rceil,\lceil(512+K)^3/3100\rceil$.
The first count applies the interval bound to the full widths and the third caps it at retained total degree $N$. For the middle count, cover the smaller expression by its full width $a_m$ (even the intermediate bracket has offset $\le-3.30+1.35$). Cover the larger by one box per initial factor plus at most $P$ test boxes. Each new test joins two positive-degree branches except for one extra at the intermediate first bracket. Products at the same anchor reuse its test. A phase missing all entering factors commutes through the inserted sharp projectors and other phases of its stage. Thus on each box add $2.02$ only once per stage, plus $.20$ for the two test conjugations and an extra unit at stage six. At each conjugation enlarge the intersection of the two covers, which stays within both enlarged covers. Ordinary boxes now fit $W=4.20+2.22(j-1)+{\bf1}_{j=6}$, the two large types $228+W,512+W$. Each test therefore contributes $\le K^3$ contacts and each initial factor $\le H$ per unit of its degree. This proves the middle bound, including the last bin by monotonicity.

Use convolution $*_c$ weighted by $L_c$ and ordinary convolution for products. Bound conjugation by $E_c(a,g)$, updating $a$ in place by adding $a_p g_qL_c(p,q)$ to bin $\min(145,p+q)$ for $p=1,\ldots,144$ successively, then multiplying bin 145 by $\exp(\sum_qg_qL_c(145,q))$ by Gronwall. For both test remainders take
$x_p=L_{c'+d'}(0,p)g_p$,
$\mathcal C(g)=E_{3c'+d'}(\tfrac12 x*_{2c'+d'}g,g)$.
Centering the projection at $1/2$ covers both terms. Time ordering halves signed pairs. For physical pairs take only $p\ge q$ and halve only at equality, using the larger first contact. Only at the first physical stage use $x_1=2(4.02)^3g_1$ by the interval average, since $3.01+1.001+2\cdot.00001+1/\ell<4.02$.

Start $b_1=1.07\nu_{-8}$, $b_{145}=\nu_{-141}$, others zero. At stage $j$ initialize the rotation bound $s=0$ and repeat $14-j$ times with $c=-7.30$,
\begin{align*}
 f&=3b^2+2b^3+b^4,\quad g=1.571(b+f),\\
 s&\gets s+b+1.571 f,\quad v=E_c(b*_cg,g),\\
 b&\gets E_c(\mathcal C(g)+v+b^2,g).
\end{align*}
In $P-T_z$ the linear off-diagonal costs $b$, higher terms $f$. Its mean linear factor is $(\pi/2)\sin(\pi t/2)$ integrating to one. The $v$ term restores conjugation of $PC(b)$. Set $b=0$ once the minimum degree $2^{i+j-1}$ after $i$ updates exceeds $N$. Set $b\gets E_{3c'+d'}(\mathcal C(s),s)$ with physical widths.
To count terms incident on a fixed block, the target interval has width one. The degree-one generator fits $3.01+.00001$, so at most $\lfloor3.01+.00001+1\rfloor+1=5$ anchors enter per axis, even at a nonintegral offset. Converting widths to block diameters including the anchor adds at most two. Thus take $z_1=6$, $n_1=125$ and otherwise $z_p=7p$, $n_p=(z_p+1)^3$. The recurrence gives
\begin{align*}
 \sum_p b_p(1.073/\theta)^p&<1.609\nu_{-79}\ \text{finally},\\
 1.571\sum_p s_p(2z_p+1)^6(1.751/\theta)^p&<.1\ \text{each stage},\\
 \sum_{j,p}s_p n_p(1.073/\theta)^p&<6.337\nu_{-7}.
\end{align*}
These bound failures, propagation and local changes. Use 145 for decreasing factors in the last bin. Rounding up at 24 significant digits suffices, bounding each $e^x$ there by $1.01$ for $x<.009$, $2.719^{\lceil x\rceil}$ otherwise.

\paragraph{Restoring the discarded terms.}
We now restore the spatial tails and degrees above $N$, bounding how much each omitted term can spread under the rotations already retained. The second sum controls chains with $\mu=.08$ since $e^{.56}<1.751$. Interpolate this to power $.30$ with the norm bound two. Weight growth $e^{.02m}$ leaves $\le8\cdot251\cdot70000$ on one decrease by $(2d+1)^{.9}e^{-\sigma G(d)}<70000$. Generator error $\nu_{-80}$ costs $<\nu_{-70}$ in the interaction picture, giving amplification $<1.1$ there and $<2\nu_8$ for exact evolution on three decreases.

Discarded products cost $\nu_{25}(1.073/\theta)^{8192}<\nu_{-2820}$ by overlap factors $<\nu_{16}$ through degree $2N$ and positive sums $<\nu_{-6}$ apart from tests. For input and generator errors $F,J'$ variation of constants costs $2\nu_8(F+\nu_{18}J'+\nu_{-2820})$ on four decreases by $D<2\nu_{17}$. Multiply error $E=\nu_{-2800}$ by $\nu_{39}$ per comparison (63 signed, six physical). The polynomial bounds signed generator error by $20E$, physical error by $200E$ including the $24E$ continuation below, test and translation. Each of five inputs with error $\le100E$ costs $\le5\nu_{28}E$ before forward evolution, allowing both tests in ten decreases. This leaves error $\nu_{-109}$ and rate $\ge.01-691\sigma-72\cdot.000025\ge.002$. Stage seven starts below $\nu_{-60}$.

\paragraph{Convergence after stage six.}
Quadratic improvement now permits iteration without truncation. At inner step $i\ge0$ set $r=j-7+i$, resetting $i=0$ for physical comparison, or $r=i$ in signed continuation. Use $\sigma=.000025\cdot2^{-r}$, $k_0=.001\cdot2^{-r}$,
$\beta=\nu_{-60\cdot1.30^r}$, $\eta=80\nu_{.25r}\beta$, $d=b$ in $T_z$. At failure strength $\beta$ the signed generators cost $22\beta$ including phases and $24\beta$ summed, giving physical strength $<\eta$ after testing and translating. Then
$\max(A\eta,D\eta(B+C\eta))<.1$ and
$50000\nu_rD^2\beta^2<\nu_{-60\cdot1.30^{r+1}}$.
Check through 21 by $x=Ru^8$ in $F_a$ and integration by parts. Thereafter $D,A,B,C$ grow by factors $\le2^{24},2^{56},2^{41},2^{89}$ while suppression gains over 200 powers. The factor $50000$ covers two commutators and evolutions with both tests ($1.21\cdot1.5\cdot4\cdot80^2<50000$), as well as the signed commutator on $C(b)$ and product. Six decreases per signed step and eight per physical comparison preserve half the stage rate $.002\cdot2^{7-j}$. Scaling signed bounds by $E/\nu_{-60}$ proves the continuation estimate.

\paragraph{One rotation for the whole band.}
We finally convert the bounds per block into the bounds on local measurements in Sec.~\ref{sec:patch-a}. To bound local changes use the third sum for terms meeting one block in weight $e^{.01G(d)}$ up to $6I(.0005)\nu_{-70}$. Later $2^r I(.0005\cdot2^{-r})\eta<\nu_{-44}$ through 21 then decreases geometrically by the same substitution. Thus the sum is below $6.6\nu_{-7}$ retaining weight $2^r e^{.0005\cdot2^{-r}G(d)}$ ($r=0$ initially). This dominates $[10(1+d)]^{.02}/3$ by $1+d\le(1+G(d))^8$, giving $\eta_{.02}<.01$ since cell diameter plus one is $\le \nu_{162}(1+d)$. A cube of radius $\nu_{105}$ meets at most eight blocks, giving change $\le16\cdot6.6\nu_{-7}$.

These local bounds hold uniformly in volume. At fixed volume summing over blocks gives norm convergence of products and adjoints. The inner replacements vanish, giving the common kernel. The physical product converges to an even, gauge and translation invariant $\mathcal U_{\rm dec}$. For any unit band vector $\psi$ the stage inputs satisfy $\psi_j\to\mathcal U_{\rm dec}\psi$. Since $V_j(\psi_j\otimes o_{\rm aux})\in\mathcal Y\otimes\mathcal H_{\rm aux}$, $\operatorname{dist}(\psi_j,\mathcal Y)\le\|V_j-I\|\to0$, proving Eq.~\eqref{eq:band-exclusion} by closedness.

Restrict the transformed physical form to its domain intersected with $\mathcal Y$, on the closure of this intersection. This closed form retains every transformed band eigenvector with multiplicity. Orthogonal vectors cost at least the next physical energy. Each inactive projector commutes with $H$, vanishes on $\mathcal Y$ and changes by less than one. For each such $P_{\rm inactive}$, $[P_{\rm inactive},\Pi]=0$ and $\|P_{\rm inactive}\Pi\|<1$. Their product is a projection and therefore vanishes.
\subsection{A physical excitation at the upper edge}\label{sec:patch-probe}

To bound the threshold from above in dynamical $\mathrm{SU}(5)$ we look for a physical excitation that cannot fit in the common vacuum sector. The mirror carries color, so the energy we measure includes the cost of neutralizing it. We first locate the signal at identity links. With dynamical links we control its energy spread directly on the smaller tori and follow its time evolution locally on the larger ones.

\paragraph{The singlet probe.}
We neutralize a first-generation $\mathrm R$ particle with a second-generation $\mathrm L$ hole. Using a different generation keeps the hole from undoing the change of parity in the first generation outside the light sector. Transport both $\overline{\mathbf5}$ fields to the origin by shortest paths in order $3,2,1$, with antiperiodic signs and $-n/2\le j_i<n/2$. Quantizing spin along axis 3, take
\begin{equation}
 \mathcal B=\frac15\sum_{\alpha=1}^5
 \mathrm R^\dagger_{1\alpha}(w_R,\downarrow)
 \mathrm L_{2\alpha}(w_L,\uparrow).
 \label{eq:band-probe}
\end{equation}
The two transported fields transform at the same site, so the color contraction preserves Gauss's law. Normalize both packets in $\ell^2$. Unitary transport preserves their norms, so $\|\mathcal B\|\le1$. Give $w_R$ the phase $e^{ik_*j_3}$ at the dispersion minimum $k_*=u_-b_0/(u_+\sqrt v)$ [Eq.~\eqref{eq:band-low-branch}]. For $y=\log_{10}n<61$ take its envelope to be the product of $(1-j_i^2/U_R^2)_+^2$ over axes, with $U_R=.8M$. For $w_L$ the product of $\cos(\pi j_i/n)$ selects the eight softest hole momenta.

For $y\ge61$ we localize both packets so that the probe has fixed spatial extent as the box grows. Take the product of $(1-|j_i|/U_R)_+$ for the particle envelope, with $U_R=5\cdot10^{48}$. For the hole take the product of $\cos^9(\pi j_i/(2U_L))$ on $|j_i|\le U_L=10^{49}$, zero outside.

For a normalized physical ground state $\Omega$ of definite momentum let $\mu(I)=\|\mathbf1_I(aH-E_0)\mathcal B\Omega\|^2$. With free hole energy $\omega_n=\sqrt3\pi/n$ and half-width $d$ we find
\begin{equation}
 \begin{array}{c|cc|c}
 y&E_*&d/\gamma&\mu([E_*-d,E_*+d])\\ \hline
 <49 &\gamma+\omega_n & .0001 & >.0159661\\
 {[49,61)} &\gamma+\omega_n & .002 & >.01434\\
 \ge61 &\gamma & .002 & >.01401778
 \end{array}
 \label{eq:band-peak}
\end{equation}
The first row covers all eleven sizes in Sec.~\ref{sec:compact-b}. Subtracting $\omega_n$ in the first two rows identifies the reference mirror scale. The physical upper bound includes the hole, giving $E_*+d<1.328313\gamma$ at $n=n_b$. In the last row the spread in hole energy is included in the width $d$, up to a small tail that we estimate separately.

At fixed links $\mathrm R_1^\dagger$ acts entirely outside the retained light modes (the patch). It reverses first-generation fermion parity on this complement, while $\mathrm L_2$ preserves it. The unique complementary vacuum has definite parity, so $P_{\mathcal Y}\mathcal B P_{\mathcal Y}=0$. If an allowed $\mathcal U_{\rm dec}$ mapped the band $\Pi=\Pi_{\le E_*+d}$ into $\mathcal Y$, then $\Pi\mathcal U_{\rm dec}^\dagger\mathcal B\mathcal U_{\rm dec}\Pi=0$. The probe, including its paths, fits the cube of Sec.~\ref{sec:patch-a} since $n<10^{61}$ or its radius is $10^{49}$. Thus $\|\Pi\mathcal B\Omega\|\le\Delta(\mathcal B)\le11\cdot10^{-6}$. But the peak lies in this band, so Eq.~\eqref{eq:band-peak} gives $\|\Pi\mathcal B\Omega\|>\sqrt{.01401778}$. This contradiction bounds the threshold from above by $E_*+d$ without assuming a particle pole.

\paragraph{Origin and width of the peak.}
At identity links let $H_1,o_1,\mathcal B_1$ denote the protected matter Hamiltonian without the join, its vacuum and the probe. The protection restores exact linear dispersion for the soft hole. For a uniform pairing field at $k_*\hat e_3$ spin down selects the lower positive branch. Its $\mathrm R$ weight is $(1-u_+k_*/\sqrt{b_0^2+u_+^2k_*^2})/2=v/(1+v)$. Opposite free momenta have complementary occupied spin projectors, giving hole weight $1/2$. The generations are independent. The five orthogonal colors and the factor $1/5$ in the amplitude therefore give the reference weight $p=v/[10(1+v)]=19/1190$.

The energy second moment about $E_*$ is $\|D_1o_1\|^2$, $D_1=[H_1,\mathcal B_1]-E_*\mathcal B_1$. To reduce the particle term to the uniform calculation, undo the fine transport in each symmetry image. It commutes with the coarse creator. Within this subsection write $\nu_j=10^j$. The creator and its commutator with $H_1$ fit with collar $D_f=42\nu_{42}$ and common boundary signs since $2U_R+2m+6D_f+20\nu_{35}<\min(n,\nu_{62})$. Restore the joined free modes for Eq.~\eqref{eq:mat-occ}. Projection there onto the trial product costs $\nu_{94}d_{\rm occ}<\nu_{-160}$ in amplitude. To propagate this error through the commutator, note that disjoint odd rows anticommute, so overlap and packet multiplicities bound the squared angular commutator norm per symmetry image by $2(4r_H+1)^3(2r_H+1)^3(2\cdot236001\delta)^2$. Both vacuum comparisons, local restrictions (coefficient sum $<\nu_{75}$) and axial hopping restoration cost $<\nu_{-110}$.

In the cube of half-width $.001$ about $k_*\hat e_3$ the unscaled positive branches differ by $(1-v)|k|>.27$. Spectral differentiation bounds weight error by $100/U_R$ and particle residual by $8\cdot10^5\delta/U_R$. Outside use norm $100$. The normalized quartic has squared second difference $\le32/U_R^4$ by Jensen on triangular averages of its second derivative (squared norms $25.6$ for the derivative, $256/315$ for the envelope). The tent has mean squared momentum chord $6/(2U_R^2+1)$ per axis. Parseval for the difference and the tent geometric sum bound tail probabilities by $97/(.001U_R)^4,60/(.001U_R)^3$.
Thus for $y<61$, $|\|\mathcal B_1o_1\|^2-p|<\nu_{-40}$ and $\|D_1o_1\|<\nu_{-80}$.

For $y\ge61$ the particle residual is below $8\nu_{-66}$. The first eight derivatives of the hole envelope vanish at its edges. Averaging derivatives over unit steps and expanding the cosine bounds the mean of $|e^{ik_a}-1|^{2j}$ on axis $a$, $1\le j\le9$, by
\[
 (\pi/2U_L)^{2j}\sum_{i=0}^9\binom9i^2(9-2i)^{2j}/\binom{18}9.
\]
Taking $j=9,1$ gives probability $<\nu_{-790}$ outside the $.001$ cube about zero and summed second moment $<36\nu_{-98}$. Inside, conversion to momenta costs a factor $<1.000001$. The hole residual multiplies the particle norm per color, so on the retained packet $\|D_1o_1\|\le8\nu_{-66}+1.000001\sqrt{.161\cdot36\nu_{-98}}<\sqrt{5.8\nu_{-98}}$, with weight error $<\nu_{-42}$.

\paragraph{Controlling the periods for $y<61$.}
Even flat links can shift the energy of a hole spanning the torus. To control this shift we bound $h=\max_\ell\|1-U_\ell\|_{\rm F}$ in the gauge in which the transporters along the paths of Eq.~\eqref{eq:band-probe} are the identity. The period holonomies then appear on the seams of the box. Use the ground-state probability $\|\Omega(U)\|^2dU$ and write $g=g_0$, $V=n^3$, $u=\max_p q_p$. All registers are active in the ground state by Sec.~\ref{sec:patch-e}.

Repeat the physical trial of Sec.~\ref{sec:patch-e} with radius $\nu_{116}$ for the constant gauge modes and the electric and magnetic square completion of Sec.~\ref{sec:patch-d} with cell spacing $\rho=ng^{2/3}/300$. Freeze the polar contraction on the leading $r=48V$ singular directions of the face Jacobian in each cell. The Jacobian changes in norm by at most $p_c=250\rho$ by fourfold incidence. When $Vu<\nu_{-50}$ the commuting fit below changes the Jacobian by $<.1/n$ in norm, using the link errors $O(\sqrt u+n^2u)$. Thus $\sigma_{r+1}<.1/n$ and at most $\nu_5$ of the first $r$ singular values lie below $1/n$, by counting shifted flat momenta.

In current singular coordinates let $P$ be the frozen contraction, $P_*$ the current maximizer and $S$ its trace advantage. For $D_h=\sum_{i\le r,\,\sigma_i\ge1/n}(1-P_{ii})$ we have $S\ge D_h/(2n)$ since $\|P\|_1\le r$. On these rows or columns $P-P_*$ has squared Hilbert--Schmidt norm $\le4D_h$. The remaining block has trace norm $\le2\nu_5+D_h$ by pinching. Optimality at the frozen point gives $S\le p_c\|P-P_*\|_1$, hence $S\le100(\nu_5p_c+48n^4p_c^2)$. Including the partition cost $45Vg^2/\rho^2$ gives $\le10^8ng^{2/3}+10^4n^6g^{4/3}$. For $Vu\ge\nu_{-50}$ the crude $\nu_{40}V$ loss fits the rough-field allowance below.

The constant trial mode contributes $g\nu_{116}/\sqrt V$, keeping logs below $a_*=\nu_{50}g$. The radial tent adds $\nu_{-228}$. Schur, Jacobian, even magnetic, orbit and singlet errors sum to less than
\[
 V(\nu_{225}a_*^2+\nu_{25}ga_*+\nu_{20}a_*^4/g^2+
 \nu_{52}n^2Vg^2)
\]
using $\|(d^*d)^{-1/2}\|\le n$ off constants and site charge $\nu_{24}$ on the singlet. Total errors are below $D_0=12\nu_{-220},12\nu_{-178}$ in order of the first two rows.

For $u\le D_c=\nu_{-417}$ compare the root period logs $A$ with the optimal commuting triple $D$ of Sec.~\ref{sec:patch-e}. Take $K=20n^2u$, $(p_0,b)=(.0115,.125)$ in Eq.~\eqref{eq:short-centering}. The commuting alternatives of mean $A$ cancel the first period variation of matter and retain probability $\ge.53$ at $D$. Bound the maximizing Jacobian trace pointwise by testing with the flat polar contraction at $D$, averaged under common diagonal rotations. This keeps the full flat trace and kills the first variation in $A-D$, which is off-diagonal. Swapping strips at fixed root costs $126nu$ inside and $250n^2u$ across seams, sum $\le1128n^4u$, combined squared speed $\le(2\cdot30450\cdot20+8\cdot10^8n^6D_c)u$. In the complementary flat vacuum the quadratic variation per center is at most
\[
 C_2=8\nu_{67}>
 \frac{12(.648\cdot1.33\nu_{14})^2}{.13\cdot236001\delta}+\nu_{45}
\]
by Eq.~\eqref{eq:ang-charge} at either insertion. The unrotated core and adjoint preserve constant registers. In the orthogonal sector Eq.~\eqref{eq:short-arrays} costs $<\nu_{-19}z_D$ per order at flat excitation energy $z_D$ (Euclidean error $10^4n^3u$, quadratic coefficient $3.2\nu_{142}q_b^2$). One vacuum insertion bounds mixed terms by $.1z_D+\nu_{46}(1128\cdot8\nu_{15}n^4u)^2$. Including the diagonal average of the gauge Jacobian leaves $.1z_D-J_0u$, $J_0=\nu_{76}V+4\nu_{20}n^4$.

To control $u>D_c$ use a sine-cosine partition on each face $p$ with angle $\theta_p=(\pi/2)\min(1,(q_p/(200g))^{1200})$. Delete the corresponding frozen polar rows on the sine branch at cost $48$ for 96 columns. Above $100g$ deletion and gradient errors are $\le(48+4\cdot1200^2/100^2)\sin^2\theta_p$, below half the available potential. Below $100g$ suppression by $2^{-2398}$ gives total error $<\nu_{-500}$. Forcing deletion on one fixed face $p_*$ retains $.8q_{p_*}^2/g^2$ and $.2Z^2/g^2$, $Z^2=\sum_{q_p\ge200g}q_p^2$. The latter covers the loss with two charges $\nu_{303}Vu$ for $u>\nu_{-340}$ and that with one charge $2\nu_{133}n^4u$ between $D_c$ and $\nu_{-340}$. For periods Cauchy--Schwarz on the spanning sheet replaces $u$ by $w=\min(u,200g+Z/n)$. Use $J_0w$ for $w\le D_c$, otherwise $\nu_{303}Vw$ since $Z\ge nw/2$.

Thus $aH-E_0\ge .8q_{p_*}^2/g^2-100-J_0u$. Testing on $R_{p_*}^{400}\Omega$, $R_p=1+q_p/(20g)$, costs $\le400$ times the squared norm in gradients. Sum over the choices of $p_*$ and apply H\"older with $T^{802}=\langle\sum_p R_p^{802}\rangle$ to get
$160T^2\le(3V)^{2/802}(820+20J_0gT)$.
Hence $T<4$, $\|u\|_{802}\le80g$, $\Pr(u>D_c)<\nu_{-879}$.

Without forced deletion the oscillator zero point penalizes nontrivial periods. On $u\le D_c$ the combined Frobenius chord $\ell_D$ of the commuting holonomies is $\le\sqrt3 h+\sqrt{31K}$ since the root periods sit on tree seams. Thus $h\le.003$ implies $\ell_D<.01$. Conversely for $\ell_D<.01$ the root logs are principal with no central seam and $\|D\|\le1.001\ell_D$. In an optimal basis $D$ is the diagonal part of $A$. Diagonalizing the largest $A_i$ is a competing fit, so $\|A\|\le\sqrt3\|D\|$. Sorting tree paths then gives $h\le3\ell_D+10n^2u$.

In this small-angle case each color-angle difference of length $d_{ab}>0$ contributes $>.28d_{ab}/n$. Fourier positivity gives nonnegative heat trace deficit, $>.58$ for $s\ge n^2/d_{ab}^2$ by the zero mode and sine bounds. Integrate against $ds/(2\sqrt\pi s^{3/2})$. For the five angle vectors $v_a$ of zero sum, $\sum_{a\ne b}d_{ab}^2=10\sum_a|v_a|^2$ and $\max d_{ab}^2\le2\sum_a|v_a|^2$, giving $\sum_{a\ne b}d_{ab}\ge7\ell_D$. For $\ell_D\ge.01$ retain $.53\nu_{-10}\ell_D^2/n$ from the atom at $D$ in the matter comparison. Indeed on $2\le t\le3$ the first Jacobi factor in Eq.~\eqref{eq:spin-sea} gains a ratio $1+e^{-t}|1-e^{ib_i}|^2/(1-e^{-t})^2$ over its minimum, and $f_t(\pi)>.7$. The $\overline{\mathbf5}$ alone suffices. With $h\le2\sqrt5$ this retains $\nu_{-16}h/n$ globally on $u\le D_c$ and $.5h/n$ for $h\le.003$, after the curvature allowance and the error of Eq.~\eqref{eq:flat-minimum}.

For $49\le y<61$, $h\le\nu_{-40}$, principal logs reduce $K$ to $1.1n^2u$, the sum to $90n^4u$ and squared speed to $7\cdot10^4u$. In the complementary vacuum the angular derivative is independent of light modes, equal on parallel edges and diagonal in color. In the full flat vacuum test the total matter energy at uniform diagonal shifts $\pm l$, $l=\nu_{-80}$. The flat minimum at either shift and the identity trial for $E_D$ bound the total derivative per edge by $C_2[l+(4\nu_{-40}/n)^2/l]+2\nu_{-75}/(Vl)<1$. Returning to arbitrary light occupations changes only the axial term. Allowing $2\cdot10^9$ for this change gives $J_2=6\nu_{72}V+2\nu_{11}n^4$ in place of $J_0$. Elsewhere $J_0D_c<5\nu_{-17}h/n$.

To convert the energy penalty into link moments take norms with respect to the ground-state link probability. Set $Y=\|h\|_4$, $\sigma=\|h\|_2$, $W=D_0+80gJ+\nu_{-210}$. Use $(a,b,J)=(\nu_{-16},10^{-4},J_0)$ for $y<49$, and $(5\nu_{-17},.49,J_2)$ for $49\le y<61$. Test on $h^{3/2}\Omega$ and $\sqrt{h+\lambda}\,\Omega$, counting at most three uses per tree edge. The rms tail above $.003$ is $\le Y^2/.003$, giving
\begin{align*}
 aY^4&\le n(WY^3+\nu_{18}Vg^2),\\
 b\sigma^2&\le n[(\sigma+\lambda)(W+Y^2/.003)+\nu_{15}Vg^2/\lambda].
\end{align*}
Taking $\lambda=\nu_{-165},14\nu_{-132}$ gives $(Y,\sigma)\le(\nu_{-122},\nu_{-135})$, then $(2\nu_{-85},14\nu_{-102})$.

\paragraph{Returning to the physical state.}
We compare $\Omega$ and $o_1$ by projecting both onto the same flat vacuum. For $u\le D_c$, $h\le.001$ the identity-subtracted matter energy $B$ satisfies $B+c\ge.1(H_D-E_D)$ with
$c=10^6(h/n+\sqrt u)+\nu_{-120}+(\nu_{90}V+\nu_{29}n^4)u$
of mean $<2\nu_{-120}$. Subtract the pure gauge lower bound on $\|\Omega(U)\|$ from the trial energy. Omitting probability $p_b\le(1000Y)^4+\nu_{-879}$ bounds the integral of $B+c$ by $A=10W+2\nu_{-120}+3\nu_{40}Vp_b$.
Test $o_1$ with the same link law. For $y<49$ count $n^2$ translates per seam and use $6nu$ elsewhere. Otherwise spread seam logs by site rotations in axis order with profile $-\operatorname{sgn}(t)(|t|-.01)_+/.98$, $t=j_i/n$. These fix the particle neighborhood and leave link logs below $2.1h/n+10^4n^2u$ by the period commutators. Color symmetry cancels the linear term, giving $A_0=3\nu_{-120}$ plus
\[
 C_2\begin{cases}
 8 n^2\sigma^2+36n^5(80g)^2,\\
 2[2.1^2 n\sigma^2+10^8 n^7(80g)^2].
 \end{cases}
\]
For $h\le h_c=\nu_{-100},\nu_{-66}$ antiperiodicity gives $H_D$ a gap $\ge1/n$. Projecting onto its vacuum ray bounds the rms component $r$ of $\Omega$ orthogonal to $o_1$ in this frame by
$r^2\le20n(A+A_0)+2p_b+2(\sigma/h_c)^2$.
Hence $r<6\nu_{-18},17\cdot10^{-6}$.

To control $D_1$ on arbitrary inputs isolate the angular bond odd in $\mathrm R$. Pack cubes of side $b=\nu_{17}$ at spacing $b+2h_0$, $h_0=1037000010$ [Eq.~\eqref{eq:prop-halo}]. Translates cover each center with probability $>.99999$. At fixed register sectors and symmetry image embed disjoint enlarged cores in separate defining tori ($b+2r_H+2<m$). Undoing one unitary per cube for all five colors leaves a fine creator of norm $\le(b_0+19^3 10^{-8})\delta$ orthogonal to the coarse mode. Restoration costs $\sqrt V b^3\nu_{-205}+4V\nu_{-500}$ by Cauchy--Schwarz. A one-body transfer of norm $t$ from five modes, divided by five, has Fock norm $\le.6t$ since in a singular basis $i$ occupied sources allow $i$ entries per column and $6-i$ per row. Using $E_*<.213\delta$ and including hole and axial errors gives
$\|D_1\|\le.6\delta\sqrt{(k_*+.213)^2+.219^2}+\omega_n+10^{-7}\delta<.7\delta$.

Differentiate the physical probe before changing frame. Each path uses an edge at most once, bounding both derivatives by 30. With $g\|\nabla\Omega\|\le\nu_{17}\sqrt V$ the electric error is $\nu_{20}Vg+10^5Vg^2$. Axial first moments cost $\nu_{26}\sigma$. Angular rows meeting the particle span $\le\nu_{139}$ sites and miss all seams. Derivatives $\le\nu_{127}$ cost $\nu_{268}n\,80g$, plus $4\nu_{-399}V$ for $u>D_c$. Sorting paths and spreading periods add $9\cdot10^6n^2\,80g+10^6\sigma$ by one-body norms. Together with $.7\delta r+2\nu_{-80}$ these bound $\|(aH-E_0-E_*)\mathcal B\Omega\|$ by $t\gamma$, $t=\nu_{-15},.00008$. Thus for $I=[E_*-d,E_*+d]$
\[
 \mu(I)\ge(\sqrt{p-\nu_{-40}}-2r-\nu_{-15})^2-(t\gamma/d)^2.
\]
Indeed the triangle inequality with $\|\mathcal B\|\le1$ bounds the total amplitude below by its reference value less $2r+\nu_{-15}$, including the frame changes. The moment bounds the omitted weight from above, proving the first two rows.

\paragraph{Excitation density for $y\ge61$.}
An arbitrarily small error per site can destroy the overlap of two vacua in a sufficiently large box. The localized packets let us compare finite-time correlations instead. To resolve the last interval of Eq.~\eqref{eq:band-peak} it suffices to control the two-point function of $\mathcal B$ through lattice time $10^{47}$ [Eq.~\eqref{eq:local-spectral-transfer}]. We first bound the matter excitation energy per site, then use locality to restrict the comparison to the region reached in that time.

In a frame close to commuting flat links $F$ let $e_F=\langle H_F-E_F\rangle/V$ be the excitation density of protected unjoined matter in the conditional state at fixed links, with $H_F$ the matter Hamiltonian at $F$ and $E_F$ its minimum. For $61\le y<104$ Eq.~\eqref{eq:middle-stationary} gives $\mathbb E e_F\le\nu_{-56}/V$ after discarding the tail in Eq.~\eqref{eq:patch-field-tail}. We need
\begin{equation}
 \mathbb E e_F<\nu_{-223},\qquad y\ge104,
 \label{eq:peak-density}
\end{equation}
averaging over links, translations and frames. We subtract the gauge zero point by matching trial and lower bounds.

For $y\ge104$ the trial energy lies within $\nu_{-231}$ per site of the oscillator and identity-link matter minima. The oscillator Gaussian leaves the curl-free modes unconfined. We cut off every real link coordinate with a broad tent. For $s=\nu_{274}$, $\xi=g/\sqrt{10}$, $U=\exp(\xi A)$ take link probability proportional to
\[
 e^{-\langle A,|\operatorname{curl}|A\rangle}
 \prod_i(1-|A_i|/\sqrt s)_+^2\,dA .
\]
Gaussian integration by parts costs $\le8/s$ per tent. Omitting one tent, the marginal on its interval is even and log-concave by Theorem~6 of Ref.~\cite{Prekopa}, hence has at least half the interval mass in its inner half. Odd terms vanish. Metric, Haar derivative and magnetic Taylor remainders are $<\nu_{30}\xi^2s^2$. Gauge averaging the probability before taking its square root lowers kinetic energy by Cauchy--Schwarz.

For $n\le4s$ take the identity-link singlet. For larger tori we limit the electric energy of transporting the charges by pairing congruent neighboring boxes of sides between $s$ and $2s$. Purify the reduced vacuum from side $40s$ with its reflected antiunitary conjugate on the partner, reproducing bulk expectations in both halves of this singlet. To compare vacuum energy densities, tile a common multiple of the two tori with copies of either vacuum. In the reverse variational bound restrict the larger vacuum to one tile, averaging the position of the cut. A term of radius $l$ crosses a cut with probability at most $6l/s$. The first moment $\nu_{12}$ thus bounds the cost of opening the boxes and comparing volumes by $\nu_{40}/s$ per site.
Transport to one root per pair along axial paths between corners by recursive bisection. Sites at distance $l$ first separate at level $j$ with frequency $\le12\cdot2^j(1+l)/s$. Canceling common prefixes leaves length $\le100s2^{-j}$. Use $n$ in place of $s$ in these two geometric estimates for the undivided torus. A straight segment of length $b$ has rms chord $\le\nu_{20}\xi\sqrt{bs}$. Removing Gaussian curvature $1/s$ leaves even log-concave tents, so completing the square bounds linear variance by $10^4bs$. Summation by parts bounds nonlinear errors by $10^3b\xi\sqrt s<1$ times the largest rms linear partial sum plus $10^4b\xi^2s$ from individual links. Thus the mean squared relative chord is below $\nu_{100}(1+l)\xi^2s$.

We will use a local charge bound in both versions of this trial. At identity links restore the joined free and reflected vacua, which leave the angular terms unchanged. Separate the bare fermion charge, bounded by $\nu_9$ per site by the orbital count. For each core and charge insertion, undo the singlet preparation and test the pins on a ball of radius $2D_f$. By Eq.~\eqref{eq:mat-occ} the amplitude off the pins is at most
\[
 (4D_f+L_p+2)^{3/2}d_{\rm occ}<\nu_{-187}.
\]
This ball contains the core, the charge and the preparation collar. Lift the pinned calculation to side $\nu_{62}$ by Eq.~\eqref{eq:mat-prep-local}. Undoing the ordinary transport in the same symmetry frame as the core leaves amplitude $<\nu_{-278}$ per nonconstant register by Sec.~\ref{sec:matter-f}. On the constant component use Eq.~\eqref{eq:ang-charge} with or without the insertion. Indeed the unrotated density preserves constant registers and replacing the core by the unitary conjugate of that density costs $<\nu_{-278}$ after normalization [Eqs.~\eqref{eq:mat-attenuation}, \eqref{eq:mat-delete} and~\eqref{eq:prop-halo}]. Even summing the register error amplitudes over the collar and using charge $7q_b$ on errors leaves the charge norm below $\nu_{21}$ on the vacuum or after a normalized core. This estimate transfers to the reduced state on either half for insertions supported there.

For relative rotations $e^K$ color symmetry cancels first order. In $e^K-1-K=\int_0^1(1-t)K e^{tK}K\,dt$ we need only vacuum and inserted charges at the ends. For kinetic variance use the double commutator of Sec.~\ref{sec:patch-e} on each half extended by zero, with $\le100sV$ path visits. Write $v_l=(2l+1)^3$. The two-charge bounds $C_l$ are
$705000v_{h_0}^2,2\nu_{-178}v_{\nu_{34}}^2,\nu_{35}$
for core, tail and axial terms at $l=h_0,\nu_{34},\nu_{59}$, from $48\cdot236001\delta\nu_{42}$, two unrestricted charges and two fermion endpoints. Including the inverse gap and free variance bounds the coefficient of $\xi^2s$ by
$\nu_{138}\sum(1+l)C_l+\nu_{20}(\nu_{182}\sum C_l+\nu_{15})<\nu_{264}$.

\paragraph{Lower bound in a general frame.}
In the lower bound we keep half the matter excitation and estimate the cost of replacing the links by $F$. The high charges on excited registers make the estimate particularly sensitive to rare large link errors. We therefore keep a stronger moment where available. Bound the Frobenius lengths of relative traceless link logs by two terms of $L^\alpha,L^2$ norms $u_\alpha,u_2$, averaging sites, fields and frames and summing axes. For $\alpha=3.95$, $Z_*=\nu_{255}u_\alpha^2+\nu_{333}u_2^2+\nu_{735}u_\alpha^\alpha$, trial comparison gives
\begin{equation}
 \tfrac12\mathbb E e_F\le\nu_{-230}+Z_*.
 \label{eq:peak-pressure}
\end{equation}
Freeze the full polar contraction on cells of width $\rho=\nu_{-250}$. Bounded incidence limits Jacobian and partition errors to $\nu_{15}\rho+\nu_{30}\xi^2/\rho^2$ per site. Choose a flat vacuum $o_F$ with definite momentum and Cartan charges, so its expectations are invariant under translations and common diagonal rotations. Average the Jacobian and the linear matter variation over these symmetries. By convexity of the trace norm only the mean diagonal displacement enters the gauge lower bound up to $\nu_{40}(u_\alpha^2+u_2^2)$. Let $F'$ denote $F$ displaced by this constant diagonal mean. To bound the linear term, evaluate $H_{F'}$ on $o_F$. Keeping this vector fixed in the expansion gives
\[
 \frac{\langle o_F,H_{F'}o_F\rangle-E_1}{V}
 \ge\frac{E_{F'}-E_1}{V}
 \ge-8\nu_{-555}-\nu_{-800},
\]
where $E_1$ is the identity-link minimum. The flat gauge and Weyl shifts are nonnegative [Sec.~\ref{sec:patch-d} and Eq.~\eqref{eq:spin-sea}]. For the remaining matter shift we use the uniform \emph{density} estimate~\eqref{eq:flat-density} below. It compares each prepared density in a common flat frame of radius $\nu_{34}+D_f$ before summing over the box. Undoing the join adds the Weyl shift and a Fourier remainder below $\nu_{-800}$ per site. The total energy estimate~\eqref{eq:flat-minimum} is needed only on smaller tori.

Large angular charges require a separate test. For each symmetry $g\in\mathcal G$ of Sec.~\ref{sec:matter-e} consider the corresponding image of the core at $j$. Let $J_{j,g}$ detect any nonconstant register of its generation within $1168\cdot10^9$ after undoing ordinary transport. On side $\nu_{62}$ restrict one common unitary to centers within $2\cdot24497\nu_{22}$. Omitted centers miss the radius-$\nu_{21}$ approximations of evolved tests, giving error $<\nu_{-900}$. Restoring reflected and free vacua leaves angular tests unchanged. Reserve $.83\delta$ per register in Sec.~\ref{sec:patch-b} since $.17\delta>\gamma$. At side $\nu_{29}$ the pin coefficient obeys $.9\gamma/4.096-\nu_{-85}>1.01/(26\nu_{45})$. Completing the square with $.01/(26\nu_{45})$ loses $<\nu_{-550}$ per site. Removing pin compression changes amplitudes by $\le2\nu_{-278}$ per register. Taking the union bound while the tests still commute and averaging with the same normalized Haar measure as in the register energy gives
\[
 \mathbb E\operatorname{mean}_j\int_{\mathcal G} dg\,\langle J_{j,g}\rangle
 \le \nu_{82}F_0,
\]
where $F_0=\mathbb E e_F+\nu_{-540}$, and $8v_{1168\cdot10^9}/\delta<\nu_{82}$. We now suppress $g$ on both the core and its test.

For core variation $D_j$ leave $J_jD_jJ_j$ unexpanded. Every other quadratic term has constant registers at one end, giving charge $\le\nu_{21}$ even with the undisplaced core or adjoint inserted before intermediate unitaries. Unrestricted charge at the other end gives $\nu_{252}(u_\alpha^2+u_2^2)$. For linear variation $R$ subtract the common vacuum value of $R-J_jRJ_j$, of norm $\le4\nu_{21}$ per occurrence. Project locally with collars $\nu_{37}$ for angular and $\nu_{52}$ for axial terms, using the free comparison below. Pin failures with $d'=620\nu_{45}$ give coefficients $\nu_{81},\nu_{106}$ of $\sqrt{F_0}$ since $v_{3\nu_{37}}d'<\nu_{162}$ and $64v_{\nu_{52}+2\nu_{37}}d'10^4<\nu_{212}$. Inverse-energy sums add $\nu_{96}$ plus $8/V$ for nearest modes. The axial first moment $\nu_{14}$ gives a combined $\nu_{121}(2u_\alpha+u_2)(\sqrt{F_0}+8/V)$.
Here one can reset all free occupations in each axial test by the plane-wave estimate below. For each hop and path offset, weight its translation average by the link variation. The commutators with one plane wave are odd, of norm $\le2\sqrt{2/V}$ before weighting, and each meets at most three translates including itself. Anticommutation therefore bounds the norm of the averaged commutator by $8/V$ times the rms weight.

For $J_jD_jJ_j$ apply H\"older jointly over symmetry images, translations, links and frames at each offset before summing path weights. Each axis occurs at most $(2h_0+1)^2h_0(h_0+1)$ times per core. With two ends, three generations and charge $\le1.002q_b$ per site of one generation, the coefficient in units of $q_b$ is bounded by $6\cdot1.002\cdot3^{1-1/\alpha}(236001\delta)(2h_0+1)^2 h_0(h_0+1)<.975$. This gives
\[
 .975\nu_{124}[u_\alpha(\nu_{82}F_0)^{1-1/\alpha}
 +u_2\sqrt{\nu_{82}F_0}].
\]
Absorb $F_0/3,F_0/48$ here and $F_0/8$ elsewhere by Young's inequality to get Eq.~\eqref{eq:peak-pressure}.

\paragraph{Constructing the frame.}
To bound $Z_*$ we control the disagreement of parallel transports on successive scales. Fix a rectangle with sides $\le N\le n$. Let $W$ be the array, over all translates, of differences of the two transports between opposite corners, divided by $\sqrt5$. As in Sec.~\ref{sec:patch-e} put $Y=((U_p-I)/\sqrt5)_p$. Swapping the two runs one step at a time gives
\[
 W=8N^2 C(U)Y.
\]
Here $C$ is a real-linear map from arrays of complex face matrices to arrays of rectangle matrices, with squared Frobenius norms summed over all locations. Each swap contributes a block of $C$ acting by left and right path transports, with sign or adjoint according to orientation and coefficient $1/(8N^2)$. There are at most $N^2$ distinct faces per rectangle and at most $N^2$ translates per face. Thus $C$ is contractive and $\|C\|_{\rm HS}\le2\sqrt V/N$ by counting 50 real matrix components.

In the gauge square replace the frozen polar contraction $R$ by $(1-C^*C)R$. Since $I-(I-C^*C)^2\ge C^*C$, the remaining magnetic energy is at least $\|CY\|^2/(2\xi^2)$. In an orthonormal invariant link basis $e_i$ with derivatives $\partial_i$, the change in the divergence is
\begin{align*}
 &-\sum_i\langle CR e_i,\partial_i(CY)\rangle\\
 &\qquad-\left\langle\sum_i(\partial_i C)R e_i,CY\right\rangle .
\end{align*}
The first term uses only the derivative of the two boundary paths, since $CY=W/(8N^2)$. They have total length $\le4N$ with at most two occurrences of each link, so $\|\partial(CY)\|_{\rm HS}^2\le30V/N^3$ counting 24 directions per link. Pairing with $CR$ therefore costs at most $(2\sqrt V/N)\sqrt{30V/N^3}$. In the second term each swap has at most $4N+4$ transport factors of derivative norm $\le\sqrt5$. Thus $\|\sum_i(\partial_i C)R e_i\|\le\nu_{20}N\sqrt V$. Absorbing this term with half the retained square in the trial comparison bounds the rms Frobenius chord between the transports by $16N^2\beta\sqrt{\mathcal R(N)}$, with $\beta=10^{-424}$ and
\[
 \mathcal R(N)=\nu_{18}N^{-5/2}+\nu_{-226}+10Z_*+\nu_{60}N^2\beta^2 .
\]

Choose the origin uniformly to average the preceding bounds over translates. For $n\le\nu_{263}$ approximate the periods $H_i$ at this root as in Sec.~\ref{sec:patch-e}. Start the frame at a simultaneous diagonalizer $S$ of the commuting approximants, with diagonal $\mathrm{SU}(5)$ roots $F_i$. The three commutator rectangles bound $\max_i\|SH_i-F_i^n S\|_{\rm F}$ in $L^4$ by $70000n\sqrt\beta\mathcal R(n)^{1/4}$. Otherwise start with $F=1$ and independent standard complex Gaussian matrices at the corners. Refine nodes $\lfloor kn/(p_1 2^j)\rfloor$, $p_1=\lceil n/\nu_{263}\rceil$, to unit spacing by trilinear interpolation at the actual length fractions, omitting duplicates. On the cover interpolate the matrices transported from parent corners $a$ to a child node $b$ by $A\mapsto F^{a-b}A U_{a\leftarrow b}$. Here $U_{a\leftarrow b}$ is the ordered product along the coordinate path traced from $a$ to $b$, acting on fields at $b$ as in Sec.~\ref{sec:compact-a}. Mark parents with any elementary face chord of the subdivision (including internal faces) $>10^{-6}$ and the root for period error $>.003$. At their child corners add independent Gaussians once per node and level.

The noise controls the probability of a nearly singular interpolant. To leave two complex directions for the last independent row, take the polar factor of the first four rows and complete by conjugate cofactors. At fixed links the reciprocal least singular value has $L^{3.98}$ norm $<10^6$. Fix a nested sequence of boxes containing the final site. On a common face only the shared nodes enter. Below the last marked parent, compare paths through any parent corner to those through the lower corner of the child. From the lower corner of the parent the two routes use at most four and two steps per axis on its subdivision. Sorting them costs at most $3(4^2+2^2)=60$ swaps per level, so the transports agree within $1400\cdot60\cdot10^{-6}$. One of the eight corners has weight $\ge1/8$ and thus contributes covariance $\ge.01$ in each row. This also applies at a Gaussian start without marks. The rows are independent since $F$ is diagonal. If the least singular value is below $z$, one row projects to length $<2z$ on a complex two-plane perpendicular to the others. The Gaussian density bounds this probability by $\nu_{20}z^4$. For a deterministic start without a marked ancestor the mean has least singular value $>.9$ since $1400\cdot60\cdot10^{-6}+3\cdot.003<.1$. Group the noise from neighboring marks by independent node and level. After the first subdivision the corners of each box are distinct on the torus. For total interpolation weight $c$ of one such noise, alignment bounds the singular values of its coefficient between $.9c$ and $c$. With $w^2=\sum c^2>0$ the resulting covariance between $.81w^2I$ and $w^2I$ gives the same bound by doubling covariance, gaining $2^{20}e^{-.2/w^2}$ for $z<.1$.

Interpolation averages edge errors per unit length. The largest chord $\Delta$ on $16\cdot36$ adjacent faces satisfies $\|\Delta\|_2\le384N^2\beta\sqrt{\mathcal R(N)}$. Each level of parent size $N$ adds at most
$(4/N)[48000\min(1,\Delta)+40\min(1,10^6\Delta)]$
in conditional $L^{600}$ from 48 swaps, matrix norm $\le1000$ and two Gaussian additions, plus $160/n$ for a marked root. Polar projection and logs cost at most 600 times the reciprocal least singular value. Apply H\"older with $\|\min(1,b\Delta)\|_\alpha\le(b\|\Delta\|_2)^{2/\alpha}$. Assign initial gradients and levels $\nu_{104}\le N\le\nu_{263}$ to $u_\alpha$, the rest to $u_2$. With $R_*=\sup_N\mathcal R(N)$ on this interval,
\begin{align*}
 u_\alpha&\le10^{20+263(4/\alpha-1)}(\beta^2R_*)^{1/\alpha}
       +\nu_{20}\sqrt\beta R_*^{1/4}+\nu_{-250},\\
 u_2&\le\nu_{167}\beta\sqrt{R_*}+\nu_{109}\beta .
\end{align*}
Use the rectangle bound at $\nu_{104}$ down to $\nu_{65}$, then face rms $\nu_{17}\beta$. Substituting $Z_*=\nu_{-224}$ gives $u_\alpha<\nu_{-247},u_2<\nu_{-314}$, hence a strictly smaller bound on $Z_*$. This closes the estimate. Indeed $\mathcal R(N)$ is affine in $Z_*$ with positive coefficients. Increasing $Z_*$ by a factor $b>1$ increases the bounds on $u_\alpha,u_2$ by at most $b^{1/\alpha},b^{1/2}$ respectively, since $2<\alpha<4$. Thus the bound on $\nu_{255}u_\alpha^2+\nu_{333}u_2^2+\nu_{735}u_\alpha^\alpha$ would remain strictly below $Z_*$ at any larger value, a contradiction. Equation~\eqref{eq:peak-pressure} now gives Eq.~\eqref{eq:peak-density}.

\paragraph{Comparing time evolutions.}
For $y\ge61$ compare $\langle\Omega|\mathcal B^\dagger(t)\mathcal B|\Omega\rangle$ to its identity-link value in lattice units. We need times of order $1/d$ to resolve the peak. With $\mu_1$ the excitation measure in $\mathcal B_1o_1$, we show
\begin{equation}
 \left|\int e^{-itE}\,d(\mu-\mu_1)(E)\right|<.00017
 \quad (|t|\le10^{47}).
 \label{eq:local-spectral-transfer}
\end{equation}
Localize matter evolution using length $B=35\nu_{46}$ for $y<104$, $32\nu_{46}$ thereafter. At fixed links keep quadratic shifts through $J=2\cdot10^7$. At rescaled endpoint distance $z$ deform the scalar step contour by $\min(z,1/40)$. Decay exponents $.4/z+jz/10$ near the ends and $j/400$ inside bound coefficients by $10^4e^{-.39\sqrt j}$ for $j\ge40000$ up to polynomial error. At exponential weight $\lambda=3\cdot10^{-5}$ the second moment through $J$ is below $22600$ by $24e^{1.2}\sqrt{80000}$ and the tail. The velocity bound of Sec.~\ref{sec:matter-b} and Taylor remainder give growth $<1.68\lambda$ for compressed shifts.

Work at fixed register sectors in the interaction picture on intervals of length $\le10^8$. Enlarge free supports by $w=36\cdot10^7$, giving tail exponent $\lambda(w-J-1.7\cdot10^8)>4600$. To see this, integrate commutators with omitted bilinears, propagating their two fields back with the complete compressed hopping. Both endpoints start at least $w-J$ outside the original support. On either retained cube the restriction error at enlargement $w+l$ is $<\nu_{-1700}e^{-\lambda l}$, even allowing $\nu_{205}$ centers and $\nu_{30}$ coefficients in absolute sum per center. Localize each interaction-picture core this way at $l=0$, paying the error in ordinary norm by unitarity.

For $R=14\cdot10^8\ge h_0+w$ take the supremum of commutator norms with contractions on radius-$R$ cubes centered at $x$, weighted by $e^{\pm\eta x_i}$, $\eta=8\nu_{-10}$. Pull the test back through each free step. Its enlargement by $w$ fits eight radius-$R$ cubes centered at offsets $(\pm w,\pm w,\pm w)$. Averaging the even observable over each successive part of this cover bounds the commutator by twice the sum of the eight suprema. Restore the free tails by successive differences in $l$, covering each by $\le\nu_{205}$ single sites. Since $\eta<\lambda/2$, the total multiplier is $\le17e^{\eta w}$, with no additive error iterated in this norm. Summing overlapping interactions bounds the speed by
\[
 \frac{2S(4R+1)^2\sinh(\eta(2R+.5))}{\eta\sinh(\eta/2)}
 +\frac{2.84+\eta w}{10^8\eta}<138
\]
with strength $S=8896\nu_{-41}$ and $\log 17<2.84$. Restore weak terms through nine ordered insertions and a tenth integral remainder. Each insertion costs $\le2\nu_{266}(2\nu_{-500}+\nu_{-650})<\nu_{-150}$ on the retained cubes. Hops beyond $\nu_{11}$ cost $<\nu_{-400}$. For a normalized insertion of radius $\nu_{34}$ the Jacobi identity and the single-site cover cost $\le\nu_{210}\exp[2\eta(\nu_{34}+R)]$ in the weighted norm. Even at speed 154,
$\nu_{49}+20\nu_{34}+30R+154\nu_{47}+\nu_{18}<80B$.
Integrating boundary commutators bounds errors at radii $80B,100B$ by $\nu_{-400}$ including restoration of protected hopping by one-body row norms.

The fitted frame need only describe the initial state. To avoid differentiating it, compare physical evolution with localized identity-link evolution transported by the probe tree. On the radius-$200B$ cube this cancels the probe paths at both times. Allow $1200B$ face swaps per edge, $N_t=2\cdot401^3\cdot1200B^4$ in all. Unitary covariant shifts, symbol bound $30$ and rank $30V$ per block give centered matter norm $<10^5V$ before averaging. Positivity, translation symmetry and the trial give face rms $\nu_{11}g$ and $g\|\partial_i\Omega\|\le\nu_{13}$. In Duhamel's formula electric derivatives act on tree and ground state or twice on the tree, leaving the fitted frame untouched. Including matter path changes with charges $\nu_{127},\nu_{130}$ and 24 generators gives error
$\nu_{47}(50\nu_{144}N_tg+24\nu_{274}N_t^2g^2)<812\cdot10^{-9}$.

\paragraph{Replacing the initial state locally.}
The tree comparison leaves the physical initial state on this cube. For $61\le y<104$ project below total matter excitation $\nu_{-46}$. By Eq.~\eqref{eq:middle-stationary} this changes expectations by $\le4\cdot10^{-5}$. Only low free excitations remain. Removing the tree costs $<10^{-8}$ by the $\nu_{-200}$ log bound and $\nu_{57}(10^{(66+153+46)/2}+10^{-58+153})$ from charge variance and mode count. For $y\ge104$ restoring the tree on the reference costs $\nu_{39}B^4\max(u_\alpha,u_2)<10^{-8}$.

For $y\ge104$ we empty free excitations locally by rotating particles and holes into empty auxiliaries. Near zero momentum a small energy density gives poor control of particle number. We treat these longest waves separately. For the rotation angle take $\theta=0$ below $\mu_0=6\nu_{-48}$ and above $1/64$, $\pi/2$ from $2\mu_0$ to $7/512$, interpolating in squared radius by the normalized primitive of $z^{300}(1-z)^{300}$. Keep outgoing rows through $2\nu_{52}$. Each rotated excitation costs $\ge\mu_0$, so translation bounds the squared expectation error by $4\cdot10^6v_{2\nu_{52}}\nu_{-223}/\mu_0<9\nu_{-12}$. Omitted Duhamel columns use $\theta\cos(s\theta),\sin(s\theta)$ times spin projectors, $0\le s\le1$. On each piece disks of radius $\mu_0/100$ give $|\theta|<30$, projector norm $<4$. Taking 300 differences bounds tails by $300!\,\nu_{22}/650^{300}$ since $100B+1.6\cdot65000/\mu_0<2\nu_{52}$. Rotating back all $<\nu_{176}$ columns adds $<\nu_{-18}$.

The full rotation multiplies each free excitation occupation by $\cos^2\theta$ and hence cannot increase $e_F$. Swap the remaining modes below $2\mu_0$ ($\nu_{-46}$ for $y<104$) with a fresh excitation vacuum. For $r=100B$ the translation average of the two-time product commutes with a normalized plane wave up to $200r^3/V$. Each commutator costs $\le2\sqrt{v_r/V}$ by restricting the wave, and disjoint odd commutators anticommute. Through momentum $k$, inverse energies sum to $\le10^4Vk^2$ apart from 90 nearest modes. Cauchy--Schwarz bounds the error in restoring these occupations by
$4\cdot200r^3(100k\sqrt{\mathbb E e_F}+90/V)$,
below $10.067\cdot10^{-6}$ at $k=2\mu_0$, or $10^{-6}$ at $k=\nu_{-46}$ for $y<104$.

The reset sea is now exact through $7/512$. Replace the free factors on the support of the join by their joined vacuum, adjoining the reflected complementary vacuum. The joined excitation is bounded by the original unjoined excitation. To recover the physical expectation, rotate in auxiliary light modes with the unjoined filled projector below $1/64$, continued to $I/2$ by $1/32$. Exchange fully through $3/256$, tapering to zero by $7/512$ with the same interpolation at order 500. The transition rotates identical seas. With disks of radius $\nu_{-10}$, 500 integrations by parts bound column tails beyond $\nu_{47}$ by $10^{11000-497\cdot47}$ including windings. Polar correction and the Fock lift amplify this by $<\nu_{2000}$. Allow collars $1000\nu_{47}$ then $D_f$ for preparation inside $\nu_{51}$. Lift with both collars to side $\nu_{62}$ before restricting. Averaging the relative unitary site by site costs twice the summed errors. The squared pin error is $\le64v_{\nu_{51}+2\nu_{37}}d'10^4\cdot2\nu_{-223}<9\nu_{-16}$ (use $\nu_{-550}$ for $y<104$).

Only the restored auxiliary covariance depends on the twist. For Poisson summation taper its spin part from zero at $250/n$ to full strength at $500/n$. Use the normalized primitive of $z^5(1-z)^5$ in squared radius here and for the fall to $I/2$. On each piece a coordinate disk of radius $|k|/8$ changes the scaled argument by $<.36$, bounding the taper by $2772\cdot1.36(.25+.36+.36^2)^5<4000$. Cauchy gives fifth derivative $\le\nu_{11}|k|^{-5}$.

The zero image cancels. For image $m\ne0$ integrate five times along $|m_i|=|m|_\infty$. For sites $x,y$ expand $(nm_i+x_i-y_i)^{-5}$ in products of powers of $x_i,y_i$. Each separated phase and power gives a rank-one spatial matrix, so the trace norm per column costs only the geometric factor $(1-2(r+\nu_{51})/n)^{-5}<2$ times the bound at zero separation. Radial integration from $250/n$ gives $\nu_{11}n^2/(9\cdot500^2)$ and $\sum_{m\ne0}|m|_\infty^{-5}<52$. Restoring at most $2\cdot169^3$ modes per weight on both meshes gives trace norm per column bounded by $[2\cdot169^3+52\cdot4\nu_{11}/(9\cdot500^2)]/V$. Differentiating the Wick determinant costs a factor four (two graded commutators per removed pair), hence error $\le75592250\cdot180v_{r+\nu_{51}}/V$. Allowing $10^{-4}$ for frame and reference changes, eight dynamical errors, four occupation comparisons and $300\cdot10^{-8}$ for pins gives
$10^{-4}+8\cdot812\nu_{-9}+4(10.067+3)\nu_{-6}+300\nu_{-8}<.00017$,
proving Eq.~\eqref{eq:local-spectral-transfer}.

\paragraph{Resolving the peak.}
We can now resolve the peak by averaging over $|t|\le T=10^{47}$. Put $u=(E-\gamma)T$. The average of $\cos[(E-\gamma)t]$ is $K=\sin u/u$, with $K(0)=1$. Thus $1-K\le u^2/6$ by averaging $1-\cos x\le x^2/2$. Outside $I=[\gamma-d,\gamma+d]$ we have $K\le1/(dT)<.51$, so $\mathbf1_I\ge(K-.51)/.49$.

Use the identity-link second moment on the retained packet and $1-K\le2$ on the discarded hole tail. Equation~\eqref{eq:local-spectral-transfer} bounds the change in the average and in the total weight at $t=0$. Hence
\[
 p-\nu_{-42}-\mu(I)
 \le\tfrac{5.8001\nu_{-98}T^2/6+1.51\cdot.00017}{.49}
 <.000722 .
\]
This proves the last row of Eq.~\eqref{eq:band-peak}.

\SupplementSection{Comparison of the low-energy spectra}{sec:band}

Below the mirror threshold the light fields could still form additional bound states. We compare the ordered physical energies with those of three left-handed Weyl generations and transverse waves coupled to constant gauge potentials. These potentials can carry both energy and color.

\subsection{A comparison Hamiltonian with no mirror fields}\label{sec:band-a}

For each group one Hamiltonian $\mathcal C$ [Eq.~\eqref{eq:band-comparator}] serves all eleven lattices of Sec.~\ref{sec:compact-b}. Use $\mathcal H$ in box units with both subtractions [Eq.~\eqref{eq:compact-H}]. The window ends at $W=16.34$ initially and $21.50$ thereafter, below $n\gamma$. The cutoff $P=46$ allows for momentum shifts by the constant fields. We fix $\bar e_f=m_f(x\rho_f)^2$ in $\mathcal C$ since Eq.~\eqref{eq:compact-tune} gives $|\bar e_f/e_f-1|<x^2$, $1/45<e_f/x^2<.060$ and $b_f=1/e_f$.

We fix momentum modulo $2\pi n\mathbb Z^3$ relative to the identity-link matter vacuum. In $\mathcal C$ subtract the momentum of one occupied spin state per retained fermion momentum, weight and generation, including boundary phases (Sec.~\ref{sec:band-d}). Also fix each generation's fermion parity and center charge (charge modulo five or hypercharge). Global center rotations leave the links fixed. Gauging the diagonal leaves $\mathbb Z_5^3/\mathbb Z_5$ or $U(1)^3/U(1)$.

In each sector with these quantum numbers, order the levels $\lambda_j,\lambda_j^{\rm cmp}$ of $\mathcal H,\mathcal C$ with multiplicities, filling missing levels by $+\infty$. We prove
\begin{equation}
 \min(\lambda_j,\lambda_j^{\rm cmp})\le W
 \quad\Longrightarrow\quad
 |\lambda_j-\lambda_j^{\rm cmp}|\le n^{-.30}.
 \label{eq:band-count}
\end{equation}
Subtracting the respective ground energies gives an error of at most $2n^{-.30}$ in box units for the corresponding excitation energies. Vacuum-sector levels of $\mathcal C$ lie much closer together (Sec.~\ref{sec:band-d}). To count individual states and determine their rotation phases we use finer bounds at selected nonzero momentum in Secs.~\ref{sec:spin} and~\ref{sec:sm}.

\paragraph{Constant gauge potentials.}
Even flat links can shift momenta~\cite{LusBox,vanBaalF}. For such links write each period holonomy as $e^{iA_i}t_i$, choosing traceless Hermitian $A_i$ (block diagonal for the subgroup) and a scalar fifth root $t_i$ of unity to minimize $\operatorname{tr} A_i^2$. This prevents a $2\pi$ eigenvalue difference from canceling the first nonzero adjoint momentum. We quantize all three matrices. Their magnetic energy starts at fourth order and vanishes for hypercharge. Neighboring choices of logarithm can describe the same links at a chamber boundary. The twists label these choices of representative. Section~\ref{sec:band-d} bounds the change in low energies when we impose Dirichlet conditions at the two walls in Eq.~\eqref{eq:band-wall}.

For traceless Hermitian $B$ with decreasing eigenvalues $b_a$ set $\ell(B)=\max_{1\le j\le4}5\sum_{a\le j}b_a/[\pi j(5-j)]$. The shortest logarithms obey $\ell\le1$ (Sec.~\ref{sec:band-b}). Take the direct sum over $5^3$ twists $t$ with Lebesgue measure in each chamber
\begin{equation}
 \begin{aligned}
 &\max_i\ell(A_i)<1,\qquad q_{\rm wall}=x^{.78},\\
 &c(A)^2=\sum_{i<j}\|[A_i,A_j]\|_{\rm F}^2<q_{\rm wall}^2.
 \end{aligned}
 \label{eq:band-wall}
\end{equation}
Frobenius norms are unnormalized, summed in quadrature on triples. For related boundary identifications in pure $\mathrm{SU}(2)$ gauge theory see Ref.~\cite{KollerBaal}. Gauss's law requires $\psi(gAg^{-1})=\mathcal R(g)\psi(A)$ with $\mathcal R(g)$ rotating particle colors. Group averaging projects onto these singlets.

\paragraph{Particles and their coupling to the constant field.}
Covariant momenta couple $A$ to two transverse adjoint polarizations at nonzero $p\in2\pi\mathbb Z^3$ and both Weyl spin components at $p\in2\pi(\mathbb Z+1/2)^3$. Impose $|p|\le P$ before adding the principal phase $\theta_{R,i}=\arg(t_i^{c_R})$ in representation $R$, where $c_{\mathbf{10}}=2$ and $c_{\overline{\mathbf5}}=-1$. We suppress $R$ when the representation is clear. Gauge frequencies and Weyl Hamiltonians are
\begin{align}
 \Omega_p&=\Big[\sum_i(p_i+\operatorname{ad}_{A_i})^2\Big]^{1/2},
 \nonumber\\
 h_p&=-\sum_i\sigma_i(p_i+\theta_i+A_i),
 \label{eq:band-modes}
\end{align}
where $\operatorname{ad}_A B=[A,B]$ and $A_i$ in $h_p$ acts in the fermion representation. Let $d\Gamma$ sum over particles including occupied negative levels. Adding the constant fields' energy and vacuum shifts $C_g,C_m$ gives
\begin{align}
 \mathcal C={}&\frac12\sum_f\left[
 \bar e_f(-\Delta_{A_f})+
 \bar e_f^{-1}\sum_{i<j}\|i[A_i,A_j]_f\|^2\right]\nonumber\\
 &+d\Gamma(\Omega)+d\Gamma(h)+C_g+C_m .
 \label{eq:band-comparator}
\end{align}
Subscript $f$ selects a factor, with $\Delta_{A_f}$ and norm in the link metric.

\paragraph{Vacuum energies.}
Modes above $P$ still shift the vacuum energy. We first compute this shift for a commuting triple $A=D$, where each color sees only a change of boundary conditions. Evaluate fermion weights $w$ and adjoint weights $\lambda$ on each $D_i$, counting multiplicities and fermion generations but excluding spin. For boundary phase $y$, shift $d$ and windings $m\in\mathbb Z^3$ set
\begin{align}
 \Phi(d;y)&=\sum_{m\ne0}
 \frac{\cos[m\cdot(y+d)]-\cos(m\cdot y)}{\pi^2|m|^4},
 \nonumber\\
 C_g^0(D)&=-\sum_\lambda\big[\Phi(\lambda(D);0)+|\lambda(D)|\big],
 \nonumber\\
 C_m^0(D)&=\sum_w \Phi(\theta+w(D);(\pi,\pi,\pi))
 \nonumber\\[-2pt]
 &\hspace{1cm}-\inf\operatorname{spec}d\Gamma(h(D)).
 \label{eq:band-sea}
\end{align}
We suppress the dependence of $C_m^0$ on the twist $t$. The gauge shift includes waves above and below $P$. We subtract $|\lambda(D)|$ for the separately quantized constant modes. In $C_m^0$ we remove the sea already counted by $d\Gamma(h)$.

To extend the shifts to noncommuting $A$ while preserving the global Gauss law, delete off-diagonal entries in a common basis rotated by $g\in G$ and rotate back to get $D$. Average $C_g^0,C_m^0$ over $g$ to obtain $C_g,C_m$ with normalized Haar weight proportional to
$(1-\|A-D\|_{\rm F}/(10^{10}\sqrt Q))_+$,
$Q=\max(q_{\rm wall},c(A))$. Use this even for commuting $A$ and outside the chamber. The weight is positive on an open set since the nearest $D$ satisfies
\begin{equation}
 \|A-D\|_{\rm F}^2\le31c(A).
 \label{eq:almost-commuting}
\end{equation}
Apply the two spectral clusterings of Sec.~\ref{sec:patch-e} with commutators bounded by $c(A)$. Diagonal deletion minimizes distance in that basis.

In the chamber $\|\operatorname{ad}_{A_i}\|<5.08$, so $\Omega_p\ge .1|p|$. Summing by $|m|_\infty$ gives $\sum_{m\ne0}|m|^{-4}<43$. Thus $|C_g|\le10^4$ and $C_m+d\Gamma(h)\ge-10^4$, including the change from $D$ to $A$. Frequencies are bounded above and away from zero, so the closed form domain consists of $H^1_0$ singlets of finite mean boson number. Uniformly small occupation tails at bounded energy and compactness at each truncation give compact resolvent.

We control the averaging by continuity. At fixed twist each unaveraged energy varies between commuting triples at distance $\Delta<1$ by at most
\begin{equation}
 10^6\big[\Delta^{.98}+(1+P)^3\Delta\big].
 \label{eq:band-modulus}
\end{equation}
Differentiating the exponential bounds the winding trace change per weight by $2\min(1,|m|\Delta)\le2(|m|\Delta)^{.98}$. Use $\le26j^2$ sites per shell $|m|_\infty=j$ and $\sum j^{-1.02}\le51$. The adjoint length sum is the trace norm of the column of adjoint actions. The retained sea shifts by at most the trace norm of the one-body change, $\le90\cdot8\cdot4(1+P)^3\Delta$.

\paragraph{Holonomy dependence of the matter vacuum.}
Flat links shift the matter vacuum primarily through the Weyl sea. To isolate it we give the linearized modes a mass by joining a reflected copy (Sec.~\ref{sec:patch-c}). We show that the energy of the first copy in the joined vacuum changes very little with the twist. Removing the join then gives the shift explicitly. Let $E_J,P_J$ be the minimum and ground projector of $H_J$ in lattice units. The first copy contributes $F=n\operatorname{tr}(P_J O_1)$ in box units, with $O_1$ its Hamiltonian without the join.

To control $F$ by the trial energy error, we remove transitions between opposite energies. On the support of the join, at lattice momentum $k$ with mass $b_J=\chi_{1/128,3/256}(k)/512$, write $h=-\boldsymbol\sigma\cdot k$. In copy space the joined block and the first-copy observable are
\[
 C=\begin{pmatrix}h&b_J\\ b_J&-h\end{pmatrix},\qquad O=\begin{pmatrix}h&0\\0&0\end{pmatrix}.
\]
Since $C^2=s_C^2 I$ with $s_C^2=|k|^2+b_J^2$, replacing $O$ by $(O+COC/s_C^2)/2$ preserves its occupied trace and makes it commute with $C$. Each occupation change costs $s_C$ and shifts the corrected observable $O_1^*$ by at most $\|O\|\le s_C$. Other sectors add, so
$|O_1^*-F/n|\le H_J-E_J$.

We need a bound per site even when the total trial energy error exceeds the gap. For two choices of commuting holonomies at the same even $n>2M$, denote the change by $\Delta$. We claim
\begin{equation}
 \frac1{n^3}\max\{|\Delta E_J|,|\Delta(F/n)|\}<8\cdot10^{-555}.
 \label{eq:flat-density}
\end{equation}
Use the singlet trial $\phi=W_{\rm s}o_{\rm s}$ of Sec.~\ref{sec:patch-c}. For any state write $w$ for the expectation of the defective cube count $X$ in trial coordinates. Equation~\eqref{eq:mat-start} and Sec.~\ref{sec:matter-f} give
\[
 \langle H_J\rangle-\langle H_J\rangle_\phi
 \ge z_{\rm p} w-f_{\rm p}\sqrt{n^3w},
\]
where $z_{\rm p}=.9\gamma/(1+6\cdot10^{-9})^3-10^{-85}$ and $f_{\rm p}=2.0001(593\cdot10^{-302}+10^{-9000})+10^{-800}$. Moving the pin bra to cubes of side $10^{42}$ costs $\le10^{-130}w$. The estimate on the resulting creation terms is uniform in volume. For each cube $U$ of side $d_0=10^{42}$ the output has a defect in $U$ and norm at most $a_0d_0^{-3/2}$, $a_0=593\cdot10^{-302}+10^{-9000}$. With $F(U)$ the defect projector, $\sum_U\langle F(U)\rangle\le(d_0+L_p+1)^3w$. Cauchy--Schwarz over the $n^3$ translates therefore bounds the expectation including adjoints by
\[
 2a_0\left(1+\frac{L_p+1}{d_0}\right)^{3/2}
 \sqrt{n^3w}\le2.0001a_0\sqrt{n^3w}.
\]
The tail contributes at most $10^{-800}\sqrt{n^3w}$ by Sec.~\ref{sec:matter-f}. Dividing by $n^3$ and minimizing over $\sqrt{w/n^3}$ gives
\begin{align*}
 \frac{|\langle O_1^*\rangle_\phi-F/n|}{n^3}
 &\le\frac{\langle H_J\rangle_\phi-E_J}{n^3}\\
 &\le\frac{f_{\rm p}^2}{4z_{\rm p}}<3.95\cdot10^{-555}.
\end{align*}

It remains to compare the two trial expectations locally. For either $H_J$ or $O_1^*$ let $A_x$ be a density centered at $x$. Truncate its paths at $r_0=10^{34}$ before periodizing, giving $A_x^{[r_0]}$. This loses less than $10^{-1000}$ per site for the ordinary and joined densities by the Fourier tail estimate following Eq.~\eqref{eq:mat-moment}. For the correction to $O$, its symbol vanishes outside the join and $s_C\ge1/512$ on the support. For the smooth step the absolute Taylor sum of orders 1 through $10^9$ at radius $10^{-25}$ is below $10^{-6}$. Indeed the coefficient of order $j$ in $e^{-1/u}$ at $u>0$ is bounded by $(2/u)^j e^{-2/(3u)}\le(10j)^j$, with quadratic substitution factor $\le10^6$ and step denominator $\ge e^{-2}$. Thus the reciprocal of $s_C^2$ is controlled by a geometric series at this radius. Integrating by parts 6000 times along a largest displacement component bounds the summed correction tail by
\[
 10^{60}\,6000!\,10^{25\cdot6000}
 \sum_{l>r_0}26l^{2-6000}<10^{-1000}.
\]

Enlarge the support to $\Lambda_x$ of radius $r_0+D_f$, $D_f=4.2\cdot10^{43}$. Since $2(r_0+D_f)+1<2M$, each such cube lifts without self-intersection. Move antiperiodic seams out by site parities and gauge the flat links to identity on the lift. Let $T_{\Lambda_x}$ be the restricted singlet preparation there, with the same site parity schedule, and $p_x$ the product of the on-site singlets. At either twist,
\[
 \langle A_x\rangle_\phi
 =\langle p_x|T_{\Lambda_x}^\dagger A_x^{[r_0]}(1)T_{\Lambda_x}|p_x\rangle+\epsilon_x,
\]
with $|\epsilon_x|<10^{-900}$. Indeed Eq.~\eqref{eq:mat-prep-local} costs less than $10^{-200000}$ relative to the truncated density norm, bounded by $10^{120}$ even counting all $(2r_0+1)^3$ displacements separately. On arbitrarily large tori one first restricts to radius $10^{312}$ with relative error below $10^{-20000}$ by the propagation estimate of Sec.~\ref{sec:matter-f} following Eq.~\eqref{eq:mat-moment}. The product is even and gauge invariant at each site. Hence the displayed local expectation is identical for the two twists, with the eight site classes equally frequent. Summing and adding the two trial errors proves Eq.~\eqref{eq:flat-density}. In box units $F$ and $nE_J$ thus each vary by at most $V_0=8\cdot10^{-555}n^4+10^{-800}$.

Undoing the join restores the Weyl sea. At $r=|k|$ the joined projector is $(I-C/s_C)/2$ and its trace against $O$ is $-r^2/s_C$. Subtracting this contribution from the free sea gives $nH_J^{\rm occ}(r)$ per weight in box units, with
\[
 H_J^{\rm occ}=-r+\frac{r^2}{\sqrt{r^2+b_J^2}},\quad
 b_J=\chi_{1/128,3/256}(r)/512.
\]
In Poisson summation the identity subtraction cancels zero winding. For $m\ne0$ angular integration gives
\begin{align*}
 &\frac{n^3}{2\pi^2|m|}
 \int_0^\infty rH_J^{\rm occ}(r)\sin(n|m|r)\,dr\\
 &\qquad=\frac{1}{\pi^2|m|^4}
       +O(10^{-1000}|m|^{-9}).
\end{align*}
Apart from $-r^2$, $rH_J^{\rm occ}$ is odd near zero and gives no endpoint term. The same 6000 integrations bound the error by $10^{50+34\cdot6000}n^{3-6000}|m|^{-6001}$, allowing four twist derivatives. The Poisson remainder is summable over nonzero windings, uniformly for even $n>2M$. Restoring physical hopping costs $<10^6 e^{-M}$ per site in lattice units (Sec.~\ref{sec:matter-c}). Thus the errors other than Eq.~\eqref{eq:flat-density} are below $10^{-800}$ per site, as used in Sec.~\ref{sec:patch-probe}. For the total energy in box units we restrict the size so that the factor $n^4$ in $V_0$ is harmless. For the three-generation matter minimum $E_m(D,t)$ and $\boldsymbol\pi=(\pi,\pi,\pi)$,
\begin{align}
 &\left|n[E_m(D,t)-E_m(0,1)]-\sum_w\Phi(\theta+w(D);\boldsymbol\pi)\right|
 \nonumber\\
 &\qquad\le 10^{-300},\qquad 2M<n\le10^{61}.
 \label{eq:flat-minimum}
\end{align}
On the sequence $n\le1.71\cdot10^{48}$ and the error is $\le10^{-360}$. Subtracting the retained sea gives $C_m^0$. To find the sign of the full shift insert $|m|^{-4}=\int_0^\infty t e^{-t|m|^2}dt$, giving
\begin{align}
 \Phi(b;\boldsymbol\pi)&=\pi^{-2}\int_0^\infty dt\,t
 \left[\prod_i f_t(\pi+b_i)-f_t(\pi)^3\right],\nonumber\\
 f_t(a)&=\sum_{m\in\mathbb Z}e^{-tm^2+ima}.
 \label{eq:spin-sea}
\end{align}
By the Jacobi product each $f_t$ has its positive minimum at $\pi$. Thus the full matter shift is nonnegative up to the stated error.

\paragraph{Derivatives of the vacuum energy.}
Resolving the splittings in Sec.~\ref{sec:spin} requires bounds on $F$ along lines $D(t)$ of unit Frobenius speed in a fixed Cartan subalgebra. On the sequence we find
\begin{equation}
 |F''|\le10^{-14},\qquad |F^{(4)}|\le10^{251}.
 \label{eq:flat-jets}
\end{equation}
Even this fourth derivative bound suffices at fields of order $x^{2/3}$. The small variation $V_0$ alone does not exclude rapid oscillations. We approximate $F$ on a short interval by a polynomial, then use its small variation to bound the derivatives at the center. The energy cost of exciting registers controls the error of this approximation.

Overlap with $\phi$ places the joined vacuum in the all-active sector. There set $B=H_J-E_{J,0}+2\cdot10^{-58}$, $A_*=O_1^*-F_0/n$, with subscript zero for identity links. The variation bound gives $B\ge10^{-58}$ and $|A_*|\le B$. Let $R$ count expected nonconstant registers after locally undoing the ordinary rotation and averaging over symmetry images. On unit vectors
$\delta R\le\langle H_J-E_J\rangle+10^{-110}\le\langle B\rangle$.
Indeed, before projection off the local pins the register terms of $Y_y$ in Sec.~\ref{sec:patch-b} sum to the full tests by $\sum_y w_y^2=1$ up to $10^{-1000}$ in local flat frames. Transfer up to a scalar costs
$512(2+n/b')^3 E<10^{-112}$.
Here $b'=1.5\cdot10^{44}$ and $E=8485\cdot10^{-132}$. Centering on $\phi$ costs this again plus $10^{-546}n^3$ and tails from Sec.~\ref{sec:matter-f}. Free light occupations leave these tests unchanged.

Write the expansion parameter as $Ut$, with $U=5\cdot10^{195}/n$ and $t$ measured from the point of interest along the line. We separate a small tail whose long paths would give poor bounds at high orders. Restrict angular terms by Eq.~\eqref{eq:prop-halo} to cubes of radius $h=1166\cdot10^9$, volume $V_h=(2h+1)^3$, leaving error $h_b=8960\cdot10^{-698}$ per center for both copies and all generations. Along $D(t)$ each density varies by site rotations generated by $a\cdot D'/n$ at offset $a$, even after partial trace since cubes lift and boundary phases stay fixed.

For site charge $G_y$ of a unit defining generator on one copy and generation, sum squared norms over centers at fixed offset and average over symmetry images. In the ordinary frame $\widehat V^\dagger G_y\widehat V$ has norm $<10^{13}$ on inputs with constant registers within $h$ of $y$. Restrict by one passage in Eq.~\eqref{eq:ang-radius}, set exterior registers constant for Eq.~\eqref{eq:ang-charge} and restore them in the flat frame, losing below $7q_b10^{-1500}$. Otherwise harmonic degree and fermion count give $1.001q_b$. Inserting the unrotated density divided by $236001\delta$ in the same symmetry image preserves these tests and bounds. Each excited register affects at most $V_h$ tests. Splitting accordingly with $(a+b)^2\le11a^2+1.1b^2$ bounds the sum by
$10^{30}n^3+1.2V_h q_b^2R$.

Measure Taylor coefficients in $\|B^{-1/2}(\cdot)B^{-1/2}\|$. At second order put one charge of the double commutator on each vector, using the insertion if both act on one side. Since $\sum_a\|a\cdot D'\|_{\rm F}\le V_h\sqrt{h(h+1)/3}$ by symmetry and Cauchy--Schwarz, summing over copies and generations and dividing by $U^2$ gives
\[
 \frac{4\cdot236001 V_h^2 h(h+1)}{(nU)^2}
 \left[\delta\,10^{88} n^3+1.2 V_h q_b^2\right]<.013.
\]
Inside the cube each further commutator costs $\le10^{174}/(nU)$ by the unrestricted bound. Replacing the full unattenuated insertion by the partial trace costs $<10^{515-817}$ per center before commutation by Eqs.~\eqref{eq:mat-attenuation} and~\eqref{eq:prop-halo}, since $6\cdot236001\delta m^{20}/N_c<10^{-320}$. For smooth quadratic terms the cutoff bounds above and in Sec.~\ref{sec:matter-b} give $<10^{110}(10^{36}/n)^j$ per center. Thus for $2\le j\le1000$ the extra cost divided by $U^j$ is at most
\[
 \frac{n^3\,10^{58}}{(nU)^2}
 \left[2\cdot10^{515-817+348}+10^{110+72}\right]<.001.
\]
The omitted remainder adds $n^3 10^{58}h_b(10^{236}/(nU))^j<10^{-10}$ through degree four using the charge on its full radius $r_H$.

For fixed-vector expectations $f$ of $B$ or $2B\pm A_*$ we have $|f''|\le.2U^2 f$ everywhere. Thus $|f'|\le2Uf$, since otherwise integration in the decreasing direction forces a zero within $1/U$. For the polynomial approximation, hold the omitted angular terms in both $H_J$ and $O_1^*$ fixed at their values at $t=0$. This changes each operator by $\le2n^3h_b$, preserving simplicity by the gap $>10^{-45}$. The variational principle and $|O_1^*-F/n|\le H_J-E_J$ bound the change in $F$ by $6n^4h_b$. We will restore the first four derivatives of the omitted terms at the end.

For the Taylor remainder we need a uniform derivative bound throughout the interval. At each real center expand the ground projector of the Hamiltonian with frozen tails on a contour of radius $10^{-58}$ about its eigenvalue. The resolvent between $B^{1/2}$ factors has norm $\le4$ by spectral decomposition. Relative Hamiltonian coefficients cost at most $2.1U$ at first order and $.1U^j$ thereafter through 1000. Weighting by $(20U)^{-j}$ gives geometric ratio $4(2.1/20+.1/380)<.5$. Expanding ket and bra bounds each projector coefficient's rank by $j+1$. Observable coefficients have norm $\le10^{340}(20U)^j$ by the charge and cutoff bounds. Thus on $|t|\le1/(200U)$ the degree-999 Taylor remainder is below $10^{-560}$ since $8n\cdot1001^2 10^{340}<10^{440}$.

Subtract the central value to use the small variation of $F$. Bernstein's inequality at $t=\cos\theta/(200U)$, $\theta=\pi/2$, bounds derivatives two and four by $b_jU^j$ times the polynomial supremum, $b_2=4\cdot10^{10}$, $b_4=16\cdot10^{20}$. To restore the frozen terms through order four weight by $\tau^j$, $\tau=n10^{-229}$. The full cube commutator costs at most
$2.002(2r_H+1)^3\sqrt{r_H(r_H+1)/3}\,q_b/n<34/\tau$.

Set $Z_h=\sum_{k=1}^4 34^k/k!$, $\varepsilon_{\rm tail}=n^3 10^{58}h_bZ_h$. The relative series changes by $\le \varepsilon_{\rm tail}$ with zero constant. Since $36U\tau+2\varepsilon_{\rm tail}<10^{-31}$, both weighted resolvents have norm $\le5$, their difference $\le25\varepsilon_{\rm tail}$, and the centered observable $\le2$ in relative norm. Integration gains $10^{-58}$. Projector coefficients through fourth order have rank $\le5$, their differences $\le10$. Thus with $24(2\cdot10\cdot25\cdot2+5\cdot5)<25000$,
\begin{align*}
 |F^{(j)}|&\le b_jU^j(V_0+6n^4h_b+10^{-560})\\
 &\quad+25000 n^4h_b Z_h/\tau^j,\qquad j=2,4.
\end{align*}
Substitution gives Eq.~\eqref{eq:flat-jets}.

\subsection{From links to physical coordinates}\label{sec:band-b}

To relate $\mathcal C$ to the links we first confine low energies to nearly flat fields. There we separate gauge rotations from constant potentials and transverse waves, controlling the cost in electric energy.

\paragraph{Cost of large plaquette fluctuations.}
Large plaquette fluctuations are costly, but localizing too tightly raises the electric energy. Let $s$ be the norm of all plaquette chords $1-U_p$ in the link metric, summed in quadrature. We take $r=x n^\alpha$ large enough for the magnetic energy for $s\ge r$ to dominate both subtractions. Inside the cutoff we allow overlap $\eta=x n^4$ between logarithm chambers and first prove the weaker bound $c(A)<q=x n^\beta$ before comparing with $q_{\rm wall}$. For $d_n=\log_{10}n$ use
\[
 (\alpha,\beta)=\begin{cases}
 (1.6335,2.1554)&d_n<45.50,\\
 (1.632,2.1538)&45.50\le d_n<46.10,\\
 (1.6303,2.15145)&d_n\ge46.10.
 \end{cases}
\]
Thus $q>q_{\rm wall}$. Use cutoffs $\chi_j$ given by cosine and sine of an angle rising linearly from zero to $\pi/2$ on $r\le s\le1.9r$. Since $\sum_j\chi_j^2=1$, localization adds electric energy density $\tfrac n2\sum_{j,f}e_f|\nabla_f\chi_j|^2$. Four plaquettes per link give $|\nabla s|\le10$. The plaquette potentials with unit coefficients sum to $s^2/2$, so $e_f<.060x^2$ gives $n\sum_p V_G(U_p)\ge8ns^2/x^2$. For $s\ge r$ the potential including matter and both subtractions exceeds $8n^{1+2\alpha}-(2\cdot10^{11}+72\cdot600)n^4>n^{4.1}$ since $(2\alpha-3)d_n>12$. Here $2\cdot10^{11}n^4$ bounds both matter contributions together. The axial shifts are unitary, so Sec.~\ref{sec:matter-b} bounds their one-body Hamiltonian by $10$ on at most $360$ states per site. Use Eq.~\eqref{eq:mat-strength} for the rest and $Z<144 n^4$.

Inside we partition by twists and choose gauge representatives
\begin{equation}
 U_{ji}=\exp i(A_i/n+xz_{ji})\,t_i^{\,\mathrm{wrap}(j,i)},
 \label{eq:band-slice}
\end{equation}
with $\mathrm{wrap}=1$ across a periodic seam and zero otherwise. We write $|z|$ for the product norm in the link metric. The Hermitian fluctuation $z$ has zero mean and vanishing ordinary divergence. We show $\ell(A_i)\le1+2\eta$, $|z|\le n^{3.290}$ and $c(A)<.60q$.

\paragraph{Choice of logarithms and cost of localization.}
The first wall selects a shortest traceless logarithm. Varying the twist allows shifts by $2\pi$ times integer vectors projected off the constant vector. Comparing squared lengths under $2\pi(\mathbf 1_S-j\mathbf 1/5)$ for $|S|=j$ gives $\sum_{a\in S}b_a\le\pi j(5-j)/5$, hence $\ell\le1$. Every shift decomposes by nested level sets into such vectors with nonnegative mutual inner products, proving uniqueness for $\ell<1$.

To localize without a jump at a tie, let neighboring chambers overlap. At each base point write the straight period holonomy as $e^{iB_i}t_i$ with principal eigenangles in $B_i$. Give zero weight unless $B_i$ is traceless. Otherwise use unit weight through $\ell(B_i)=1$, tapering linearly to zero at $1+\eta$ before the branch cut. Multiply over directions and average over bases to preserve translations. Some twist has weight $\ge1/125$. Subtract $.001$ from each, take positive parts and normalize in Euclidean norm. Each link occurs in $n$ of $n^3$ lines, giving initial derivative $O(1/(n^2\eta))$. Normalized squared gradients sum to $\le10^{100}/(n\eta^2)$. The radial cost is $\le.030\cdot100(\pi/1.8)^2 n^{1-2\alpha}$, giving total below $n^{-2.16}$ since $(2\alpha-3.16)d_n>4$.

\paragraph{Covering the nearly flat links.}
To approximate the links by a constant field we match the three periods at one base point. Each surviving $t$ has positive weight before averaging at a fraction $\ge.001$ of bases. At such a base $b$ form $E$ by Eq.~\eqref{eq:band-slice} with $A_i=B_i$ and $z=0$. For the axis-ordered path $P_m$ from $b$ of displacement $m\in[-n,n]^3$ on the cover, compare the two transports by setting $k_m=U(P_m)^{-1}E(P_m)$.

We estimate errors in the defining $\mathbf5$ with the Frobenius norm. Swapping orthogonal steps costs one plaquette chord, at most $3s/n^{3/2}$ in root mean square over bases. Commuting periods, appending an edge and comparing $P_{m+n\hat\imath}$ with a period followed by $P_m$ require at most $3n^2,3n,3n^2$ swaps respectively. Sum the root mean square errors of the swaps and average the squared bounds over displacements for which both paths are defined. Allowing a factor $10^4$ in root mean square excludes fewer than $.001$ of the bases by Markov's inequality, so one base with positive weight works for all three estimates. Applying the logarithm divided difference twice to the period commutator gives $c(A)\le10^{12}\sqrt n\,s$. Each $E$ plaquette then costs at most $10^{12}s/n^{3/2}$. Since periods agree at $b$,
\begin{align*}
 \|U_{b+m,i}k_{m+\hat\imath}-k_m E_{b+m,i}\|_{\rm rms}
    &\le 10^{14}s/\sqrt n ,\\
 \|k_{m+n\hat\imath}-k_m\|_{\rm rms}
    &\le 10^{14}\sqrt n\,s .
\end{align*}

Moving a period past a path sweeps at most $3n^2$ plaquettes with bounded multiplicity. Cauchy--Schwarz gives uniform error $10ns$ for $U$, hence distance $\le10^{15}ns$ between lifts including $E$. The $k_m$ need not be periodic. At each site average over its lifts with weights $\prod_i(1-|m_i|/n)$, which sum to one. Neighboring weights differ by $\le1/n$ with changes summing to zero, gaining this factor on the period error. Project the averages back to $G$, retaining the block structure for the subgroup. Within $.001$ of $G$, polar projection with scalar determinant correction is equivariant on both sides and $100$-Lipschitz by the inverse square-root series. The rotated links lie within $10^{25}ns$ of $E$ in product norm.

\paragraph{Removing longitudinal fluctuations.}
Factor out the central seam elements before taking link logarithms. They cancel from the adjoint action. We impose zero divergence by a periodic rotation $e^{iu}$ with mean-zero site generator $u$. Set $(du)_{ji}=u_j-u_{j+\hat\imath}$ and transport the second term by $E$ in the adjoint for $d_A$. With $L_i$ the right-translated exponential differential at $A_i/n$, the divergence of link logarithms linearizes at $E$ to $d^*L^{-1}d_A$. At periodic momentum $p$ and eigenvalue $b$ of $\operatorname{ad}_{A_i}$ the multiplier of $L_i^{-1}d_{A,i}$ is
\[
 -2i e^{ip_i/(2n)}
 \frac{\sin[(p_i+b)/(2n)]}{\operatorname{sinc}(b/(2n))}.
\]
Here $\operatorname{sinc}t=\sin(t)/t$ with value one at zero. For $\ell<1.011$ we have $|b|<5.1$, so the shift cannot cancel a nonzero $p_i$. In the first zone, concavity of sine bounds the ratio of the shifted to the unshifted sine below by $1-5.1/(2\pi)$ for $p_i\ne0$. Thus pairing with $d$ gives real part $\ge.05d^*d$ even when the three $A_i$ do not commute. Also $\|u\|_\infty\le10^4\|du\|_2$ by Cauchy--Schwarz and $n^{-3}\sum_{p\ne0}(n/|p|)^2<10$ in the zone.

Let $\delta_0\le1.02\cdot10^{25}ns$ be the initial $\ell^2$ logarithm error. If $\delta_0=0$ the divergence already vanishes. Otherwise the exponential series bounds nonlinear terms by $10^4\|u\|_\infty(\delta_0+\|d_Au\|_2)$. The gradient gap $\ge4/n$ gives $\|d_Au\|_2\le8\|du\|_2$, so the divergence pairs positively with $u$ on $\|du\|_2=10^3\delta_0$. Brouwer's theorem gives a zero inside. Since $\|L^{-1}\|\le2$ the final error is $\le16002\delta_0$. Absorbing the mean shifts $A$ by $\le16002\delta_0/\sqrt n<\eta/10$, leaving $|z|\le16002\delta_0/x<10^{29.50} n^{1+\alpha}<n^{3.290}$.

To bound $c(A)$ average $1-U_p$ over sites, canceling terms linear in $z$. The squared Frobenius norms of the averages sum to $\le6s^2/n^3$ by Jensen. Two derivatives bound the remainder by $10^3 x^2|z|^2/n^3$. At $z=0$ the displacement has the norm of the constant-link commutator. Taking logarithms costs a divided difference $\le1.001$ on each side. Hence $c(A)\le 2.46\sqrt n\,s+10^4 x^2 |z|^2/n<.59q+.01q$ since $(\beta-\alpha-.5)d_n>.92$.

The representative is unique up to global rotations. If $k$ relates two representatives in one patch, its neighbor difference transported on opposite indices by the constant fields has norm $\le x(|z|+|z'|)$. On nonconstant modes the sine bound applies to fundamental eigenvalue differences, so $\|dk\|_2=O(x(|z|+|z'|))$. Thus $k$ is uniformly close to a constant. Factor out the constant minimizing summed squared intrinsic distances. The remaining small logarithm $u$ has mean zero by stationarity. Pairing the vanishing divergences with $u$ gives $.05\|du\|_2^2\le 10^4\|du\|_2\|u\|_\infty (x|z|+100\|du\|_2)$. The supremum bound forces $u=0$ even for $|z|,|z'|\le n^{3.3}$. Patches with $\ell<1-\eta$ are disjoint at these radii since the mean line holonomy error $\le10x|z|/\sqrt n$ puts a majority of bases strictly in the same center cell.

\paragraph{Localization at finer energy resolution.}
Section~\ref{sec:spin} needs a smaller localization error to resolve splittings. We widen the overlap to $\eta=.001$ and let the exterior energy pay for the rapid variation of the radial cutoff. Equation~\eqref{eq:short-unprojected} gives $\mathcal H\ge-4$ even before imposing Gauss's law, so we can allow charged auxiliary states in lower bounds.
Take the radial angle to be $\frac\pi2(e^{\beta_s u}-1)/(e^{\beta_s}-1)$ with $\beta_s=n^{2.1}$, $u=(s-r)/(.9r)$ in the transition. Its slope is at most $10\beta_s(\chi_{\rm out}+e^{-\beta_s})/r$ for sine cutoff $\chi_{\rm out}$. The exterior energy absorbs the first term of the radial cost bound $n^3\chi_{\rm out}^2+e^{-n^2}$. Thus for unit vectors $\psi$ and inner cutoffs $\chi_t$ (the radial cosine times each normalized twist weight),
\begin{align}
 \langle\mathcal H\rangle_\psi\ge{}&
 \sum_t\langle\chi_t\psi,\mathcal H\chi_t\psi\rangle \nonumber\\
 &+n^{4.1}\|\chi_{\rm out}\psi\|^2
 -e^{-n^2}-10^{110}x^2/\eta^2 .
 \label{eq:band-chambers}
\end{align}
Both errors are below $x^{3/2}/10$ on the sequence.

\subsection{Comparing the two Hamiltonians on a gauge slice}\label{sec:band-c}

As the constant field $A$ moves, the vacua of the omitted modes move with it. We need a gap to excitations of these modes and a bound on the electric energy of following their vacua. With both in hand we can estimate the error of replacing the lattice theory by $\mathcal C$ [Eq.~\eqref{eq:band-form} below].

First, the sector with any inactive register costs over 100 in box units. Its projector is link independent, gauge invariant and conserved (Sec.~\ref{sec:matter-e}). Inside the partition of Eq.~\eqref{eq:short-unprojected} the fixed-link bound of Sec.~\ref{sec:patch-e} gains $.98n(\delta-10^{-110})$ with $n\delta\ge103.80$. Completing the electric square recovers $Z$ within $10^{-12}$ including localization. Outside, the potential leaves at least $(312-144)n^4$ after subtraction. Henceforth work on the active subspace with $\ell<1.005$, $c<q$, $|z|<n^{3.3}$.

\paragraph{Matter outside the momentum cutoff.}
Call all matter except the retained Weyl modes the hard sector. We separate a few extra modes to see how much an excitation just beyond $P=46$ costs. At $z=0$ compress $n\sum_A(\mathcal D_A[\rho U]-E_{\rm m})$ to states with empty $\mathrm L$ modes through $\Lambda=48$. Tensor this compression with the Fock space of the removed modes and add back $d\Gamma(h)$ through $\Lambda$. The compression and the shell $P<|p|\le\Lambda$ together give the hard Hamiltonian $H_{\rm h}$, with the identity-link subtraction of Eq.~\eqref{eq:compact-H}. Each axial hop sees $(p_i+\theta_i+A_i)/n$ along its axis. Section~\ref{sec:matter-b} and divided differences through $(\Lambda+1000)/n$ bound the splitting error and its derivative by $x^9$, including $360\cdot121^3$ labels and the box factor $n$.

For commuting $D$, twist and color shift a fermion momentum by at most $\sqrt3(4\pi/5+2\cdot2.55)<13.3$. Unwinding the seam (Sec.~\ref{sec:band-d}) moves labels by at most $2\pi\sqrt3$. The relabeled modes fit in the radius-60 antiperiodic ball of free modes. Outside it free modes cost at least $60-\sqrt3(12\pi/5+2\cdot2.55)>38$. Inside, an omitted occupation change costs at least $P-13.3$. The join acts only on free modes, so the complement costs at least the joined gap [Eq.~\eqref{eq:band-sharp}]. Thus $H_{\rm h}(D)$ has a unique vacuum $v_D$ with gap
at least $g_{\rm h}=\min(32.7,.995n\gamma)$ up to splitting errors. Its energy $E_{\rm h}(D)$ agrees with $C_m^0(D)$ within $2\cdot10^{-360}$ by Eq.~\eqref{eq:flat-minimum}.

\paragraph{Dependence of the hard vacuum on the constant field.}
The hard gap persists for noncommuting $A$. A norm bound using the largest allowed register charge would lose the gap. Instead we charge each excited register its energy. Choose a diagonal deletion $D$ with $d=\|A-D\|_{\rm F}\le30\sqrt{c(A)}$. Then $d<4\cdot10^{-159}$ and $d/n<3\cdot10^{-207}$. Take unit Frobenius derivatives at fixed momentum labels. The weight $T_D^2=1+H_{\rm h}(D)-E_{\rm h}(D)$ controls the excited register count.

Differentiating a transport marks a step of the path from a site $y$ to the center of the density. This inserts a charge $G_y/n$ on the transported field, in the generator direction carried back to $y$. Differentiating the conjugation gives two placements, one on either side of the density. Split each density by Eq.~\eqref{eq:prop-halo} into a core of strength $\le4a_c$, $a_c=236001\delta$, and a remainder. By convexity the integral of the sum of absolute coordinate offsets over unit cubes bounds link occurrences on one side by $C\le(3\pi/2)(1037000011)^4$, so $4a_c C<.3332$. The remainder has norm below $10^{-620}$ before transport and $<10^{116}$ link occurrences.

Undo the ordinary rotation in a local flat frame. Test whether all registers within $h_r=1166\cdot10^9$ of $y$ are in the constant harmonic. On success the charge norm is below $10^{13}$ even after a normalized density or adjoint insertion [Eq.~\eqref{eq:ang-charge}]. Sum squares over centers at fixed offset and average over a common symmetry transformation. For $\|T_D\psi\|\le1$ the squared norms failing this test at radius $b$ sum to at most $2V(b)/(n\delta)$, $V(b)=(2b+1)^3$. Attach a minimizing retained sea and fill the joined free block without changing these tests, then count translates as in Sec.~\ref{sec:band-a}.

To reduce $V(b)$ shorten the test to $h=1.2\cdot10^9$. On the side-$10^{62}$ torus commute the pulled-back charge divided by $7q_b$ with each exterior register unitary. The forward single-site tail at $h$ is $10^{-600}$ by Eq.~\eqref{eq:prop-halo}. Averaging over exterior registers costs $48\cdot10^{186-600}$ in normalized units and permits adjoining constant registers through $h_r$ then removing them. Differentiating the smooth rotation and its phase gives a quadratic plus scalar for the charge compressed to constants, accurate to $10^{-59}$ in original units. Its projected error $f<10^{-150}$ in Sec.~\ref{sec:matter-d} gives norm error $\sqrt{2f+f^2}$ before projection. Move the charge to the opposite vector in each error term at cost $10^{13}$.

At $D$ test both vectors in the derivative commutator. For two failures allow $14q_b$ per failed test. For one, Cauchy--Schwarz gives $4\cdot10^{13} n^{3/2}\sqrt{2V(h)/(n\delta)}<10^{104}$. For two successes the same test occurs for every center at fixed $y$. Haar invariance lets us use a common flat frame there. We sum the rows before taking the norm of their commutator with the compressed charge. In each of 24 directions, marking the path to $y$ gives normalized unrotated rows with coefficients bounded by $2\cdot10^{10}$ and absolute sum $\le5C$. Each Majorana pair meets its row center and occurs at most twice. Orthogonality in normalized trace bounds the coefficient norm by $\sqrt{2\cdot5C\cdot2\cdot10^{10}}<10^{25}$. Diagonalize the compressed charge in disjoint Majorana pairs. Their absolute coefficients sum to at most its norm after centering the spectrum. For $R=\sum_{k<l}r_{kl}\gamma_k\gamma_l$ with real coefficients, $\|[\gamma_i\gamma_j,R]\|\le4\|r\|_2$. Only pairs sharing one index contribute, giving two Majorana linear combinations multiplied by single Majoranas. Thus the commutator costs $4\cdot10^{38}$ per direction before multiplying by $4a_c$.

Away from $D$ use the longer test. Each array of translated charges, bare or with insertion, has norm $\le1.25\cdot10^{166}/\sqrt n<10^{144}$ since
\[
 4[10^{26} n^4+(7q_b)^2 V(h_r)/\delta+10^{30}n]<10^{332}.
\]
Telescope path products so the first difference acts on the input with coefficient $\le2d/n$, conjugating directions by fixed prefixes. Pairing with the opposite array costs $4C10^{288}d/n<10^{126}$ per occurrence. Directions change by at most $4Cd/n$. Replacing the core by the unrotated contraction in these estimates costs below $7q_b10^{49-310}n^3$ by Eqs.~\eqref{eq:mat-attenuation} and~\eqref{eq:mat-delete}.

Divided differences bound the axial one-body derivative by 110 (three blocks per axis with color, matrix and arc factors $2,\sqrt{15},\pi/2$). Thus, allowing twelve lists of terms (four per generation) and both placements, throughout the segment
\[
 \begin{aligned}
 \|T_D^{-1} H_{\rm h}' T_D^{-1}\|
 &\le120\left[10^{127}+\frac{28q_b V(h)}{n\delta}\right]\\
 &\quad+10^7 n^3<6\cdot10^{153}.
 \end{aligned}
\]
The last term includes successes and axial terms. With $\epsilon=6\cdot10^{153}d<.00003$, min--max leaves gap $\ge(1-\epsilon)g_{\rm h}-2\epsilon-10^{-6}$. This exceeds $D_{\rm h}=16.40$ initially and $21.60$ thereafter.

\paragraph{Derivatives on the vacuum.}
To differentiate the hard ground projector $\Pi$ we need only mixing with excited states. We can then gain a square root of the volume by estimating fluctuations in the vacuum. We show $\|(1-\Pi(D))H_{\rm h}'(D)v_D\|\le10^{36}n^{3/2}$. For the axial bilinear $J_a$ use $\langle J_a(H-E)J_a\rangle=\langle[J_a,[H,J_a]]\rangle/2$ in a ground state of energy $E$ of the split Hamiltonian $H$. Both sectors contribute nonnegatively. Before splitting the one-body rank is at most $360n^3$. Other densities are at most quadratic in coarse fermions, hence have frequencies below $2\cdot10^4$ under conjugation by $e^{itJ_a}$. Cauchy's bound at radius $1/(2\cdot10^4)$ with growth $\le e$, the box factor and density bound give $10^{14}n^4$ for the double commutator, including splitting error below one. Divide by the hard gap to bound the squared norm.

For the other densities we estimate the variance in a locally prepared state. Divide the centers into eight cubes of side $n/2$ and lift the cubes separately with antiperiodic signs and collars (Sec.~\ref{sec:matter-f}), since $n/2+2(42\cdot10^{42}+10^{36})<n$. For a cube sum $J$ use $\|(1-\Pi(D))Jv_D\|\le\|(J-a)v_D\|$ with $a$ the ordinary vacuum expectation on the lift below. Passing to the protected hard vacuum changes the ray by $<10^{-990}$ by the flat gap and hopping error. Attach the joined free vacuum since $J$ leaves $\mathrm L$ untouched. By $X\ge P_+$ and Eq.~\eqref{eq:mat-occ} the joined vector lies within $\sqrt2\,n^{3/2}10^{-254}$ of $W_{\rm s}o_{\rm s}$ up to phase.

Lift the trial expectation of $(J-a)^\dagger(J-a)$ to side $10^{62}$ by Eq.~\eqref{eq:mat-prep-local}. Undo the ordinary preparation in one common symmetry frame per cube. Each ordinary defect test on the transformed trial has amplitude $\le10^{-278}$ (Sec.~\ref{sec:matter-f}). Summing squared tests bounds the cost of projecting onto the ordinary product throughout the support and collar by $\sqrt{10^7n^3}\,10^{-278}$ in vector norm.

Restoring the homogeneous rotation $B$ gives constant registers and quasifree fermions. On this input each commutator at fixed path position has norm $\le10^{15}$. The nonconstant part excites a register within $h_r$ of the mark by Eq.~\eqref{eq:ang-radius}. The constant component is quadratic up to compression error, with one endpoint there since noncommuting Majorana pairs share one index. After centering only pair creation contributes. The orthogonal Majorana basis change preserves the coefficient norm and conversion to creation pairs costs at most two.

Fixing an excitation or either endpoint bounds nonempty pattern and pair multiplicities by $V(h_r)$ and $2V(h_r)$ before the basis change. Cauchy--Schwarz bounds each squared norm per volume by $64 V(h_r)10^{30}$ including the cubes. Compression costs $10^{-57}n^3$ in norm. Using unrestricted charge on the vector errors costs at most $16\cdot10^{126-249}n^3$ in units of $n^{3/2}$. Sum with $4a_c C<.3332$. The bound allows a phase common to both placements at the marked link or a single site charge without its free part.

Higher derivatives will control the vacuum energy through fourth order in $A$. At orders $l=2,3,4$ put one outermost charge on each vector, including the density with that vector if both charges are on the same side. The array bound becomes $2\cdot10^{166}/\sqrt n$ after displacement since $14q_b C d/n<10^{-42}$ by telescoping. On $v_D$ use $10^{19}n^{3/2}$ by the constant-register and product estimates. Each internal charge costs $7q_b$. Thus between $T_D^{-1}$ factors the bound is
\[
 \begin{aligned}
 &4\cdot10^{8+38(l-1)+332}n^{-l}(7q_b)^{l-2}\\
 &\qquad+10^{8-620+250l} n^{4-l}+10^{32}n^4 .
 \end{aligned}
\]
The first mark uses $4a_c C$, later ones at most $10^{38}$ choices, with $10^8$ for lists, directions and orders including repeats. The next terms bound the full remainder and axial hops. For the latter apply Cauchy on the unit disk with growth $\le e^{2M/n}$ and nonconstant coefficients of absolute sum below two by Parseval on the derivative. With one input fixed to $v_D$ the first term at $l=2$ becomes $4\cdot10^{8+38+166+19}$, giving $\|T_D^{-1}H_{\rm h}''v_D\|\le2\cdot10^{232}$.

Compress $H_{\rm h}(A)-E_{\rm h}(A)$ to $v_D^\perp$. Its inverse between $T_D$ factors costs at most $3/(2-4\epsilon)$ since $T_D^2\ge3$ there. The vacuum projector at $D$ is invariant under diagonal color rotations. Since $A-D$ is off-diagonal, the linear term in the vacuum expectation vanishes. Taylor expansion and the Schur complement give, for $b=10^{36}n^{3/2}+10^{232}d$, $|E_{\rm h}(A)-E_{\rm h}(D)|\le d^2(10^{232}+3b^2)<10^{233}d^2.$ The ground vector at $A$, scaled to have overlap one with $v_D$, changes by at most $2.05db$ in $T_D$ norm.

Define $T_A$ as for $T_D$. Between $T_A^{-1}$ factors the first four operator Taylor bounds are $\mathcal B=4\cdot10^{154}$, then $10^{289},10^{407},10^{526}$, allowing factors two each for changing weights and centering the first derivative. On the moving ground state the vector change gives the first two bounds $U=8\cdot10^{110},V=10^{247}$. With overlap fixed to one, the projected equation with reduced inverse $\le2$ bounds the vector coefficients in energy norm by
\begin{align*}
 u_1&=2U,\qquad u_2=2(V+\mathcal B u_1),\\
 u_3&=2[10^{407}+(10^{289}+V+Uu_1)u_1+\mathcal B u_2].
\end{align*}
The fourth energy coefficient costs $10^{526}+10^{407}u_1+Vu_2+Uu_3<10^{532}$. Normalizing the vector gives
\begin{equation}
 \|\Pi'\|\le10^{112},\quad\|\Pi''\|\le10^{270},\quad
 |E_{\rm h}^{(4)}|\le24\cdot10^{532}.
 \label{eq:band-jet}
\end{equation}
For a common vacuum basis, radial transport by $[\dot\Pi,\Pi]$ gives an equivariant unitary $U_H$ with $U_H^\dagger\Pi(A)U_H=\Pi(0)$. Its derivative is bounded by the endpoint generator plus integrated curvature. Mixed second derivatives cancel by antisymmetry, leaving $20\sup\|\partial\Pi\|^2$ per unit length. Thus $\|\partial U_H\|\le10^{236}$ even on excited states.

\paragraph{Electric energy on the slice.}
Electric energy measures derivatives along and across gauge orbits. Write $X_{ji}=A_i/n+xz_{ji}$ and for ordinary difference $\nabla$ set $D_0=(\nabla^*\nabla)^{-1/2}$ on mean-zero gauges. Thus $\|\nabla D_0u\|=\|u\|$. In the link norm, with $\delta X$ tangent to the slice and $D_0u$ generating a site rotation, the right-translated differential is
\begin{align*}
 J(\delta X,u)_{ji}={}&L_{X_{ji}}\delta X_{ji}+(D_0u)_j\\
 &-e^{i\operatorname{ad}_{X_{ji}}}(D_0u)_{j+\hat i}.
\end{align*}
To invert $J$ at $z=0$, apply $D_0\nabla^* L_X^{-1}$ to its output. This removes $\delta X$ and leaves $D_0\nabla^* L_X^{-1}d_A D_0 u$. Its real part as an operator is at least $.05$ by Sec.~\ref{sec:band-b}. Substitution then determines $\delta X$. Since $\|d_A D_0\|\le1+5.1\sqrt3/4$ and $\|L_X^{-1}\|\le1.001$, we have $\|J^{\pm1}\|\le200$ with room for the perturbation at $|z|<n^{3.3}$. Fourier summation bounds row norms of $D_0$ by 100, hence the Frobenius derivative of $J$ by $10^6$ in unit directions. For $r_f=\sqrt{e_f}/x$ the inverse metric $G_z=J^{-1}\operatorname{diag}(r_f^2)J^{-\mathsf T}$ differs from $G_0$ at $z=0$ by at most $10^{14}x|z|$.

For site rotations $k$, constant rotations $g$ act freely by $(k,X)\mapsto(kg^{-1},gXg^{-1})$ without changing the links. Fixing $k$ at one site and absorbing the constant gauge tangent into the slice gives a triangular change to mean-zero variations with constant Jacobian. Multiplying by $|\det J|^{1/2}$ to use Lebesgue measure gives electric energy $n/2$ times the squared norm in $G_z$ of $((x\partial_A/\sqrt n,\partial_z)\psi-x b\psi,\ x Q_0\psi).$ The trace derivative bounds $b=\tfrac12\nabla_X\log|\det J|$ on the slice by $10^{11}n^{1.5}$. Gauss's law replaces orbit derivatives by skew matter generators $Q_0$ along $D_0u$ of array norm at most $10^{126}n^{2.5}$.

\paragraph{Transverse oscillators.}
At quadratic order in $z$ the waves are harmonic oscillators. We choose coordinates in which their ground state has fixed width as $A$ changes. Translation invariance separates the constant kinetic block and forbids a linear magnetic term in $z$. For the nonconstant transverse block $K_z$ of $G_0$ and magnetic Hessian $nM_z$ there, set
\[
 S=(K_z^{1/2}M_z K_z^{1/2})^{1/2},\quad
 z=B y,\quad B=K_z^{1/2}S^{-1/2}.
\]
Including the Jacobian gives frequencies $nS$ and vacuum proportional to $e^{-|y|^2/2}$. At $D$ the covariant difference for adjoint weight $\lambda$ is $(d_{D,p})_i=1-\exp[i(p_i+\lambda(D_i))/n]$. Let $R_d$ project perpendicular to $d_{D,p}$ and $J_\perp$ restrict $L_X$ to the ordinary transverse plane. Block inversion and the linearized curl give
\[
 K_z=r_f^2(J_\perp^*R_d J_\perp)^{-1},\qquad
 M_z=r_f^{-2}|d_{D,p}|^2 J_\perp^*R_d J_\perp .
\]
Thus $nS=n|d_{D,p}|$ on both polarizations, between $.1|p|$ and $3|p|$ since $|\lambda(D_i)|<5.1$.

To follow the waves from $D$ to $A$ we need bounds that remain useful down to the first nonzero momentum. Scale out $\delta_p=|d_{0,p}|$ at $p\ne0$. Put $K=K_z$, $\widetilde M=M_z/\delta_p^2$, $\mathsf Q=K^{1/2}\widetilde M K^{1/2}$ per block. At $D$ the contractions $J_\perp,R_d$ give $K\ge r_f^2>1/45$. Metric and shifted chord bounds give $K\le10^5$, $10^{-5}\le \mathsf Q\le158^2$. Continue to complex displacements of norm $u|p|$ using opposite Fourier modes and inverse links. For $u\le10^{-6}$ we have $\|\widetilde M\|\le10^{25}$. Indeed each plane uses at most four normalized traces with coefficients $\le45$. The exponential integral bounds the link displacement from identity by $400\delta_p$. The commutator identity then bounds the displacement of the plaquette $U_{\rm pl}$ and its inverse by $10^7\delta_p^2$. Fourier factors cancel the site sum, bounding second variations by $2(4\cdot6)^2<10^4$. Opposite edges cancel in the first variation at zero background up to $1000\delta_p$. Integrating the second variation bounds the first by $10^7\delta_p$. Differentiating $(U_{\rm pl}-1)(U_{\rm pl}^{-1}-1)/2$ twice proves the bound.

For $u\le10^{-60}$ Cauchy's estimate bounds the change in $\widetilde M$ by $10^{32}u$. The multiplier $1/\delta_p$ gives changes $\le10^6u$ in $J$, hence $\le10^{14}u$ in $K$. For matrices bounded below by $a>0$ a perturbation $R$ of norm $<a/2$ changes the principal root by at most $\|R\|/\sqrt a$, integrating $2\sqrt s\|R\|/[\pi(s+a)^2]$ in the resolvent formula. Thus $K^{1/2},\mathsf Q,\mathsf Q^{1/2}$ change by at most $10^{20}u,10^{39}u,10^{42}u$. Cauchy's estimate on circles of radius $10^{-60}|p|/2$ along the segment gives
\begin{equation}
 \begin{gathered}
 .01|p|\le n S_p\le100|p|,\qquad
 \|\partial^l(n S_p)\|\le10^{L_l}|p|^{1-l},\\
 (L_1,L_2,L_3,L_4)=(44,105,167,230).
 \end{gathered}
 \label{eq:band-osc-jet}
\end{equation}
Here $2|p|/\pi\le n\delta_p\le|p|$. Also $\|B\|\le10^6\sqrt n$, $\|\partial B^{-1}\|\le10^{50}$ by differentiating $S^{1/2}K^{-1/2}$.

\paragraph{Holonomy dependence of the gauge vacuum.}
The gauge vacuum, like the Weyl sea, responds to flat holonomies. At commuting $D$ the shift $\operatorname{tr}(nS)/2-Z$ agrees with $C_g^0(D)$ within $3\cdot10^{21}/n^2$. Its first variation toward $A$ vanishes by diagonal symmetry. Summing Eq.~\eqref{eq:band-osc-jet} over at most $26j^2$ momenta with $\|p/(2\pi)\|_\infty=j$ bounds the second and fourth derivatives by $10^{130}n^2$ and $10^{250}$.

The long-distance Fourier coefficients come from the cone at zero momentum. For $m\ne0$ the Fourier coefficient of the lattice dispersion $|2\sin(k/2)|$ is $-1/(\pi^2|m|^4)$ up to $10^{18}|m|^{-6}$ by comparison with $\Delta^2|k|=-8\pi\delta_0$. On complex lines of radius $s/32$ about $k$, $s=|k|$, the difference from continuum length is bounded by $10s^3$ by the sine series for $s\le1$ and the real chord lower bound and cosine series otherwise. Cauchy's estimate bounds derivatives through order seven by $2\cdot10^{15}s^{3-l}$. Integrate directly for $s\le1/|m|$ and seven times by parts along $m$ outside, separately on the zone and continuum. Periodic faces cancel, the inner boundary uses derivative differences through order six and a smooth cutoff at infinity gives zero in the limit. The differentiated radial integral costs $8\pi\cdot10^{15}|m|$. The momentum sum selects multiples $nm$ with prefactor $n^4$. Use $\sum_{m\ne0}|m|^{-6}<43$. Removing the separately quantized constant modes gives the length subtraction in Eq.~\eqref{eq:band-sea} up to the sine error.

\paragraph{Energy comparison on the slice.}
After applying $U_H^\dagger$ and changing to $y$, both vacua are independent of $A$. To compare quadratic forms before contracting the chambers, extend $\mathcal C$ to $\mathcal C_{\rm ext}$ by adding $D_{\rm h}[1-\Pi(0)]$ and the omitted oscillators through the zone edge with zero points subtracted. For these oscillators replace $v=p_i+\operatorname{ad}_{A_i}$ in $\Omega_p$ by $2n\sin(v/2n)$. Keep the scalar averages and use the Dirichlet form on the enlarged $A$ domain of Sec.~\ref{sec:band-b} with the full oscillator space in $y$. For vectors supported on the chart
\begin{equation}
 \mathcal H\ge\mathcal C_{\rm ext}
 -10^{22}n^{-2}-10^{11}n^{-2}(\mathcal C_{\rm ext}+10^6).
 \label{eq:band-form}
\end{equation}
On the hard matter vacuum the reverse bound holds with the errors added, even for excited oscillators.

An energy estimate on $\nabla_z$ alone would include the extensive zero point. We use oscillator annihilators to keep this contribution out of the leading errors. In the original matter basis let $T=B^{-\mathsf T}B^{-1}$, $a_z=\nabla_z+Tz$, $\Sigma=(2T)^{-1}$. Normalize the sum of squared norm, slow kinetic energy at $G_0$ and oscillator form $O=n a_z^*K_z a_z/2$ to one. Then $\|a_z\psi\|\le10^4/\sqrt n$ and restoring the zero point $\le10^5n^4$ gives $\|\nabla_z\psi\|\le10^7 n^{3/2}$. Extending by zero and using $z=\Sigma(a_z+a_z^*)$ gives $\||z|\psi\|^2\le 2\operatorname{tr}\Sigma+4\|\Sigma a_z\psi\|^2\le10^9 n^3.$ Indeed the shifted chord bound and continuity give $\|\Sigma\|\le3\cdot10^5 n$, $\|\Sigma_p\|\le5\cdot10^6 n/|p|$ with $\sum_{p\ne0}|p|^{-1}<n^2$.

Cubic terms require one extra power of $|z|$. Use $f=(1+|z|^2)^{1/4}$. Support and $|\nabla f|\le1$ give $\|f\psi\|^2\le2\cdot10^5n^{3/2}$ and $O[f\psi]\le5n^{3.3}$. Repeating both estimates gives
\[
 \int |z|^3|\psi|^2\le10^{14}n^{4.5},\quad
 \int |z|\,|\nabla_z\psi|^2\le10^{18}n^{4.5}.
\]
Thus the metric change on slice derivatives and cubic magnetic remainder together cost $10^{35}xn^{5.5}$. Support bounds the weighted slow derivative square by $10^{12}n^{2.3}$. Three plaquette derivatives cost below $10^{15}$ before $nx$, counting four edges and incidences.

The matter derivative $v$ at $xz=0$ costs $10^{127}$ per link component in lattice units, allowing $12\cdot2\cdot4\cdot7q_b\cdot.3332$ for cores and $10^{10}$ for tails and axial hops. Since $v$ is Hermitian and independent of $z$, the derivative in $a_z$ contributes only an imaginary expectation. Using $2\Sigma T=1$ gives $\langle\psi,z\cdot v\psi\rangle =2\operatorname{Re}\langle\Sigma v\psi,a_z\psi\rangle.$ Thus the linear term costs $10^{142}xn^3$. At fixed offsets the products of translated field lengths sum to at most $|z|^2$. With two path insertions the second-order coefficient in lattice units is below
\[
 12\cdot72^2\cdot160(4a_c10^{76}+10^{-450+232})
 (21q_b)^2+10^{88}<10^{300},
\]
including the axial second moment by Parseval. This costs $10^{320}x^2 n^4$ in the form.

In the orbit cross term at $G_0$ we can replace $\partial_z$ by $a_z$ since $Q_0$ is skew and $Tz$ real. The constant--orbit block vanishes. Thus this term costs $10^{137}xn^3$, the metric correction $10^{150}x^2 n^{8.3}$ by support and the orbit square $10^{260}x^2 n^6$. The measure correction costs $10^{28}xn^4$. Changing to $y$ adds $(\partial B^{-1})z\cdot\nabla_y$ and half its divergence to a slow derivative. Since $\|\nabla_y\psi\|\le10^{10}n^2$ by the frequency bound, the square root of slow kinetic energy changes by at most $x(10^{70}n^{5.3}+10^{240})$ including hard transport. Squaring against this kinetic energy alone and adding the preceding errors costs below $10^{10}n^{-2}$ even allowing a factor ten to exchange normalizations.

The two vacuum energies change from $D$ by at most $10^{260}c(A)$ together since both first variations vanish. For constant quartic energy $V_C$, $c(A)^2\le10^{10}x^2 V_C$, so this costs $10^{-5}n^{-2}V_C+10^{535}n^2x^2$. Apply Eq.~\eqref{eq:band-modulus} since each commuting sample lies within $r_D=10^{13}(x^{.39}+\sqrt q)$ of $D$. Comparing frequencies via $D$ costs $10^{50}d$ relatively by Eq.~\eqref{eq:band-osc-jet} and the sine matrix derivative. Linearizing the sine through $P$ adds $10^3(1+P)^2/n^2$ relatively.

The constant kinetic metric and plaquette energy have relative errors below $10^{10}/n^2$. The linear term cancels in $L_X^*L_X$. For the plaquette the integral commutator of exponentials factors out $[A_i,A_j]/n^2$. The squared norm is even in $1/n$ by conjugation, and two further derivatives cost below $(8\cdot100)^2$ per trace. Replacing $e_f$ by $\bar e_f$ costs $2x^2$ relatively. Since scalar and fermion terms exceed $-2\cdot10^4$ by Sec.~\ref{sec:band-a}, $\mathcal C_{\rm ext}+10^6$ controls the positive energies. This proves Eq.~\eqref{eq:band-form}.

\paragraph{Energy on the discarded subspace.}
To recover the root lengths subtracted in $C_g$ and expose the hard gap, localize real constant coordinates by sine and cosine cutoffs of spacing $x^{2/3}$ at cost $10^8x^{2/3}$. Choose a commuting deletion at one point per cell, within $2r_D$ of all its samples. In each simple factor complete the kinetic and quartic squares as in Eq.~\eqref{eq:spin-squares}. One quarter of the trace norm of their commutator matrix bounds the energy below by the root length sum up to $10^5r_D$. Average the bound on each component in a fixed spectator basis with that on its complex conjugate. This cancels the term linear in slow momenta without Gauss's law. The Abelian kinetic energy is positive.

After cancellation both winding terms are nonnegative by Eq.~\eqref{eq:spin-sea} and the cosine bound. The retained fermions change by at most $10^{20}(1+P)^3r_D$. Thus $\mathcal C_{\rm ext}\ge-10^{-6}$. Both omitted vacuum projections commute with it. Each omitted oscillator costs at least $.99(|p|-10)$ through momentum 700 and $.63(|p|-40)$ beyond by the chord bound. Hence the lower bound off the product vacuum is $D_{\rm h}-10^{-6}$.

\subsection{Counting levels by the variational principle}\label{sec:band-d}

To compare the $j$th levels in one symmetry sector we map the span of the first $j$ states in each direction. We must control every superposition and show that projection onto the retained space preserves the dimension.

\paragraph{Separating the chambers.}
The commutator wall lies at high magnetic energy. For $q_*=\min(q,q_{\rm wall})$ use sine and cosine cutoffs linear in angle over $1/2<c/q_*<3/4$. Differentiating the commutators gives cost $10^{26}x^2/q_*^2<n^{-3}$. Outside, $V_C\ge10^{-12}q_*^2/(4x^2)$ leaves energy above $n^3$.

The logarithm wall can cross a flat direction, so the magnetic energy need not suppress states there. Instead we move their support inside the chamber by contracting $A\mapsto(1-5\eta)A$, $\eta=xn^4$, preserving norm by the inverse square root of the Jacobian. This takes $\ell\le1+2\eta$ to $\ell<1-\eta$ and decreases $c$. The cost fits the errors in Eq.~\eqref{eq:band-form} by homogeneity of the constant terms and the frequency derivative bound. Use Eq.~\eqref{eq:band-modulus} at sample distance $10^{13}(x^{.39}+\eta)$ and $10^{20}(1+P)^3\eta$ for the retained fermions.

\paragraph{From lattice states to comparison states.}
For the lower bound on $\lambda_j$ first embed isometrically, assigning inactive states energy $D_{\rm h}$. Partition active states in $s$, then in holonomies (Sec.~\ref{sec:band-b}). The inner pieces vanish near the enlarged slice boundary. Apply Eq.~\eqref{eq:band-form}, the commutator cutoff and the contraction. Extend by zero before projecting onto oscillator states. Assign exteriors energy $n^3$. The direct sum form $\mathcal L$ satisfies
\[
 \mathcal H\ge(1-10^{12}n^{-2})\mathcal L-10^{23}n^{-2}.
\]
For $\lambda_j\le W+.025$ the first $j$ states map to a span with Rayleigh quotients $\le\lambda_j+n^{-.32}$. Project onto interiors with hard matter and omitted oscillators in their vacua. The discarded subspace reduces $\mathcal L$ and costs at least $D_{\rm h}-10^{-6}$, strictly more. Hence no nonzero vector projects to zero and no quotient increases. Min--max gives $\lambda_j^{\rm cmp}\le\lambda_j+n^{-.32}$. For any unit state of mean energy $E\le W$ the discarded squared norm satisfies
$\beta_{\rm out}\le(E+n^{-.32}+10^{-6})/D_{\rm h}$.

\paragraph{From comparison states to physical lattice states.}
For the upper bound attach both vacua. To stay on the slice impose the commutator cutoff and partition over $1<|y|/n^{5/2}<2$. Frequencies $\le600n$ bound the cost by $10^4n^{-4}$. Outside, the oscillator potential $\ge .001|y|^2$ leaves energy above $n^3$ after subtracting at most $10^5n^4$ and allowing scalar and fermion terms.

Contract $A$ and undo the coordinate changes. The interiors satisfy $|z|\le2\cdot10^6n^3<n^{3.290}$, occupy disjoint patches and extend by zero by the Dirichlet condition. Singlet invariance makes extension by Gauss's law~\eqref{eq:compact-gauss} unambiguous. The cutoffs preserve the hard vacuum, so the upper bound applies. Keeping exteriors at $n^3$ and repeating the dimension argument gives $\lambda_j\le\lambda_j^{\rm cmp}+n^{-.32}$ for $\lambda_j^{\rm cmp}\le W+.025$. If either level is at most $W$ both bounds apply, proving Eq.~\eqref{eq:band-count}.

\paragraph{Preservation of quantum numbers.}
The hard vacuum contributes to the translation phase. We show that its momentum accounts for the reference subtraction in Sec.~\ref{sec:band-a}. Translation $f(j)\mapsto f(j-\hat\imath)$ moves the seam. Rotating by $t_i^{-1}$ on the new zero plane restores it, giving phase $e^{-i(p_i+\theta_i)/n}$ including the antiperiodic sign.

For $t_i=e^{2\pi i l/5}$, $0\le l\le4$, choose diagonal $Z_i'$ with $5-l$ entries $2\pi l/5$ and $l$ entries $2\pi(l-5)/5$. Unwinding by $k_j=\exp(-i\sum_i j_i Z_i'/n)$ turns twisted translation into ordinary translation followed by $\exp(-iZ_i'/n)$. For a weight $w$ of $R$ write $\theta_w=\theta_R$ and relabel by $p+\theta_w=p'+w(Z')$ with antiperiodic $p'$. Each component of $w(Z')$ has magnitude $\le12\pi/5$ and differs from its principal phase $\theta_{w,i}$ by $\le2\pi$. In the radius-60 ball of $p'$ labels the filled momentum vanishes by reflection and the zero weight sum. The omitted spins thus cancel the retained reference momentum of Sec.~\ref{sec:band-a}.

At identity links uniqueness makes the vacuum outside the ball a singlet. It is even since $\mathcal T_{\rm rev}$ squares to parity. Its momentum, zero Cartan weight and parity persist along the gapped diagonal twist path and under the splitting error. Both momentum balls have even size by reflection. At $A=0$ the central seam preserves full $\mathrm{SU}(5)$, giving a singlet even for the subgroup. Thus both maps preserve translations and each generation's parity and center charge. Neutrality gives total twist in $2\pi\mathbb Z^3$. Since the particle terms preserve momentum labels, resolve $\mathcal C$ in additive total momentum. In each joint eigenstate below $W+1$ the mean absolute oscillator momentum is at most $10(W+1+2\cdot10^4)$ by $\Omega_p\ge.1|p|$. Retained labels add at most $10^{12}$, so the total momentum has magnitude below $\pi n$ and is unambiguous.

\paragraph{A singlet trial for the ground energy.}
We can bound the physical ground energy and test the resolution of the comparison with the same family of singlet states. Excite only constant modes. Fill one negative-energy spin state of $h_p(0)$ per retained momentum and weight at trivial twist and attach the transverse vacuum. Each filled multiplet is a singlet by unit determinant. In link-orthonormal coordinates $\xi_f=xA_f/\sqrt{\bar e_f}$ the kinetic term is $-x^2\Delta_\xi/2$. For $0\le E\le W+1$ normalize the radial factor
\[
 c_r\chi(|\xi|/r)e^{i\sqrt{2E}|\xi|/x},\qquad r=x^{2/3},
\]
where $\chi(u)=[(u-1)(2-u)]_+^3$. The product $v_E$ has vacuum quantum numbers and lies inside both walls since $\|A\|_{\rm F}\le500r$. Two derivatives on the phase give $E$. The radial Laplacian, sea cancellation at zero and Eq.~\eqref{eq:band-modulus} give $\|(\mathcal C-E)v_E\|\le10^{60} (x\sqrt E/r+x^2/r^2+r^4/x^2+r^{.98}).$ Indeed $u^{d-1}\le2^{71}$ for $d=3\dim G$ and $\int u^{d-1}\chi^2du\ge(3/16)^6/2$ on the middle half. Each sample has norm $\le500r$ and the retained operator changes by $\le10^{20}(1+P)^3r$. At $E=0$ the trial energy is below $10^{-100}$. Lifting this trial bounds the physical minimum by $nE_0\le10^{-100}+n^{-.30}$ with the two subtractions of Eq.~\eqref{eq:compact-H}. This is the upper bound used in Sec.~\ref{sec:patch-d}. It is independent of mirror exclusion with dynamical links.

\paragraph{Resolution of the spectral comparison.}
The residual places a comparison level within $10^{-23}$ of every $0\le E\le W+1$. A single extra vacuum-sector level between $0$ and $W$ could therefore shift the ordered energies by much less than $n^{-.30}$ and escape detection by Eq.~\eqref{eq:band-count}.

\SupplementSection{Handedness from the physical spectrum}{sec:spin}

A chiral theory and its reflection have the same energies but opposite helicities. We distinguish them by rotating a moving gauge singlet about its momentum. Isolating this singlet requires much finer resolution than Eq.~\eqref{eq:band-count} provides. A colored three-fermion state might combine with the spatially uniform gauge field to form an additional singlet. We must show that such a state lies outside the window in which we count the levels.

\subsection{The spectrum at one momentum}\label{sec:spin-a}

A body diagonal admits a $2\pi/3$ lattice rotation. On each of the eleven $\mathrm{SU}(5)$ lattices of Sec.~\ref{sec:compact-b} take $x=(25/13)10^{-424}$ and $g=g_{05}$ from Eq.~\eqref{eq:compact-tune}. In units of $1/L$ choose a shortest antiperiodic momentum,
\begin{equation}
 p=\pi(1,1,1),\qquad h=|p|,\qquad \hat p=p/h .
 \label{eq:spin-momentum}
\end{equation}
Three free Weyl fermions at $p$ cost $3h$. At total momentum $3p$ we prove that exactly 54 physical states, counted with multiplicity, have excitation energy $\le3h+x/2$ above the vacuum. All others at $3p$ cost more than $3h+20x$.

\paragraph{Counting the singlets.}
We first count the Weyl states whose quantum numbers we will recover on the lattice. Write $T,F$ for particles in the $\mathbf{10},\overline{\mathbf5}$ and $t,f$ for holes in the conjugate representations. With one helicity each at $p$, the singlets belong to
\begin{equation}
 \bigwedge\nolimits^3\!
 \left[\bigoplus_{A=1}^3(T_A\oplus F_A\oplus t_A\oplus f_A)\right],
 \label{eq:spin-wedge}
\end{equation}
where $A$ labels generations and the exterior power imposes Fermi statistics.

A global center rotation of one generation, including its pairing field, leaves the links and the Hamiltonian unchanged [Sec.~\ref{sec:band-a}]. Define $c_A$ modulo five by the phase $e^{2\pi i c_A/5}$ under $e^{2\pi i/5}\mathbf1$ acting on generation $A$. The filled sea is even with $c_A=0$ in each generation [Sec.~\ref{sec:band-d}]. Each constituent flips its generation's parity and adds $2,-1,-2,1$, respectively, to $c_A$ modulo five. Gauss's law requires $\sum_A c_A=0\bmod 5$, allowing only $FFT$, $TTf$ and their conjugates.

Consider first the familiar $FFT$ singlet~\cite{DRS,PSReview}. We contract only color indices, with each constituent in its helicity state at $p$. The invariant $F_a F_b T^{ab}$ is unique since $\bigwedge^2\overline{\mathbf5}$ occurs once in the tensor square of $\overline{\mathbf5}$. The two $F$'s are antisymmetric in color with equal momenta and spins. Symmetric generation labels give $6\cdot3=18$ states.

In $TTf$ the unique contraction $\epsilon_{abcde}T^{ab}T^{cd}f^e$ is symmetric in the $T$ colors. Antisymmetric generation labels give $3\cdot3=9$ states. Including conjugates gives 54.

\paragraph{Resolving the helicity.}
Generation parities and center charges are exact even though species numbers can change. For a triple, odd parity in each generation requires one constituent per generation, leaving three assignments per type or 12 states. Among these, $(c_1,c_2,c_3)=(2,2,1)$ selects $T_1T_2 f_3$ alone.

The active rotation $\mathcal R_{\hat p}$ by $+2\pi/3$ about $\hat p$ preserves the cube and $3p$~\cite{MooreFleming}. We take the spin lift continuous from zero angle, giving phase $\exp(-2\pi i s/3)$ for helicity $s$. The positive level of $-\boldsymbol\sigma\cdot p$ has $s=-1/2$. A hole at $p$ removes the negative level at $-p$, also of spin $-1/2$ along $\hat p$, and carries its conjugate phase. Thus $s=+1/2$ for holes, giving $T_1T_2 f_3$ the phase relative to vacuum
\begin{equation}
 e^{i\pi/3}e^{i\pi/3}e^{-i\pi/3}=e^{i\pi/3}.
 \label{eq:spin-phase}
\end{equation}
Spatial inversion followed by a half-turn about $(1,-1,0)$ fixes $3p$ and takes $\mathcal R_{\hat p}$ to $\mathcal R_{\hat p}^{-1}$. At fixed charges the reflected theory thus gives the conjugate phase. Among the 54 states, $FFT$ and its conjugate give 36 phases $-1$, while $TTf$ and its conjugate give nine each of $e^{\pm i\pi/3}$.

The phase is exact on the lattice (Sec.~\ref{sec:spin-e}) and measures angular momentum modulo three. To infer individual helicities, suppose each species in each generation has one helicity $\pm1/2$ and the phases multiply. A product $-1$ forces all three signs to agree. The three $FFT$ assignments with distinct generations share particles pairwise, relating all six particle signs. Their conjugates likewise fix a common hole helicity. Equation~\eqref{eq:spin-phase} then requires particle helicity $-1/2$ and hole helicity $+1/2$.

\paragraph{Energy resolution.}
The three fermions have equal velocities, so a constant potential couples at first order to their total color charge, zero on a singlet. The leading shift measures quadratic fluctuations of the potential.
Within each parity, charge and rotation sector we match physical energies $E_{\mathcal T}$ to predictions for triples $\mathcal T$ in representations $R_1,R_2,R_3$, ordering each list with multiplicity. With $E_{\rm vac}$ the physical vacuum energy, set $D_{\mathcal T}=L(E_{\mathcal T}-E_{\rm vac})-3h$. Write $C_i$ for the constant gauge potential $A_i$ of Eq.~\eqref{eq:band-slice}. In the matrix problem below we use $X_i$ for the rescaled potential, here $X_i=\sqrt5 C_i/(5g^2)^{1/3}$. Let $S_5$ be the variance of one color component of $X_i$ in the ground state of $H_5$ [Eq.~\eqref{eq:spin-matrix}]. With $\sum_\alpha (t_R^\alpha)^2=C_2(R)\mathbf1$ in the normalization of Sec.~\ref{sec:compact-a}, we prove
\begin{equation}
 \left|D_{\mathcal T}
 -\frac{g^{4/3}S_5}{5^{1/3}h}\sum_{j=1}^3 C_2(R_j)\right|
 \le 3\times10^{-4}x^{4/3}.
 \label{eq:spin-energy}
\end{equation}
The Casimirs $C_2(F)=12/5$, $C_2(T)=18/5$ give sums $42/5,48/5$ for $FFT,TTf$ and leading ratio $8/7$ [Eq.~\eqref{eq:spin-ratio}].

The cutoffs $3h+x/2$ and $3h+20x$ separate these $O(x^{4/3})$ shifts from constant gauge excitations of order $x^{2/3}$. To prove this separation we must exclude competing levels at other holonomies and bound the cost of neutralizing a colored triple.

\subsection{A threshold bound including the constant gauge modes}\label{sec:spin-b}

Even a flat connection can lower the energy of a fermion by shifting its momentum. At fixed total momentum, a net shift from the constant potentials requires the fermions and gauge waves together to carry color. By Gauss's law the constant modes must then carry the opposite charge. We bound the cost of carrying this charge and show how it offsets the saving.

\paragraph{Separating the constant potentials.}
We first separate the modes that can contribute at threshold. In $\mathcal H=LH$ with the subtractions of Eq.~\eqref{eq:compact-H}, inactive registers cost $>100$. On the active space treat $C$ as slow and all other variables as fast. We use the gauge-slice comparison of Eq.~\eqref{eq:band-form} before rescaling the constant potentials to fit the smaller domain. This lets us keep the actual couplings. In $\mathcal C_{\rm ext}$, projection onto the hard matter vacuum and fixed oscillator numbers per momentum preserves support in $C$ and global color. The discarded sectors cost $\ge16.40-10^{-6}>3h+.075$ [Sec.~\ref{sec:band-c}]. So do occupations above $10n$ since each quantum costs $\ge.01(2\pi)$ and vacuum terms exceed $-2\cdot10^4$. The remaining fast space contains the retained Weyl modes and up to $10n$ transverse quanta, including wave momenta above $P$.

Use $U\cdot V=2\operatorname{tr}(UV)$ on color matrices, so $|C|^2=2\|C\|_{\rm F}^2$. The fast color generator $\mathcal Q(B)$ along $B$ has norm $\le M_Q|B|$, $M_Q=10^3n$, counting $\le360\cdot121^3$ fermion labels and $10n$ adjoint quanta. For $P_i=-i\partial_{C_i}$ the slow energy in these coordinates is
\begin{equation}
 K_C=\frac{g^2}{2}\sum_i |P_i|^2+
    \frac{1}{2g^2}\sum_{i<j}|i[C_i,C_j]|^2 .
 \label{eq:spin-K}
\end{equation}

\paragraph{The energy cost of a momentum shift.}
To resolve the shift by color weight we approximate $C$ locally by commuting $D$. As in Sec.~\ref{sec:band-c}, Cartesian sine and cosine cutoffs at spacing $x^{2/3}$ cost $\le10^8x^{2/3}$. Choose $D$ nearest to one occupied point per cell. Then $\|C-D\|_{\rm F}\le\rho=40\sqrt q$ throughout by Eq.~\eqref{eq:almost-commuting} and $c(C)<q$ [Sec.~\ref{sec:band-b}]. Each joint eigenvalue $u$ of the $\mathcal Q(D_i)$ gives a total momentum shift. Momentum labels already include center twists.

To relate this shift to $K_C$, write the action of $e^{i\tau B}$ on the fast states as $e^{i\tau\mathcal Q(B)}$. Differentiate the equivariance condition of Sec.~\ref{sec:band-a} at $\tau=0$ and then set $B=C_3$ in any spatial frame. This gives
\[
 V_{\rm lin}=\sum_{j=1,2} i[C_3,C_j]\cdot P_j=\mathcal Q(C_3).
\]
Completing squares gives
\begin{align}
 2(K_C+V_{\rm lin})={}&g^2|P_3|^2+g^{-2}|i[C_1,C_2]|^2
 \nonumber\\
 &+\sum_{j=1,2}|gP_j+i[C_3,C_j]/g|^2 .
 \label{eq:spin-squares}
\end{align}
There is no ordering term since the adjoint action is skew.

For a normalized state supported in one cell let $v_a$ list the components of the two shifted momenta, $gP_3$ and $i[C_1,C_2]/g$. The positive Gram matrix $\langle v_av_b\rangle$ has trace norm $2\langle K_C+V_{\rm lin}\rangle$. Subtracting its transpose gives
\[
 \langle K_C+V_{\rm lin}\rangle\ge
 \tfrac14\|\langle[v_a,v_b]\rangle\|_1 .
\]
The commutators are linear in $C$, so evaluating them at $D$ costs $\le10^5\rho$ in trace norm. On a root $\alpha$ write $b_i=\alpha(D_i)$ for the difference of diagonal entries. Up to sign the block is
\[
 \begin{pmatrix}
 2b_3&0&-b_1&-b_2\\
 0&2b_3&-b_2&b_1\\
 -b_1&-b_2&0&0\\
 -b_2&b_1&0&0
 \end{pmatrix}.
\]
Its eigenvalues $b_3\pm|b|$ each occur twice. Thus one quarter of the trace norm is $Z_0(D)=\sum_\alpha|\alpha(D)|$, counting both signs of each root.

We now recover the energy cost of carrying charge. Let $\varphi$ be the product of the real cell cutoff and an equivariant state. Let $\Pi_u$ project onto shift $u$ and take axis 3 opposite to $u$ (arbitrarily at zero). Neither the cutoff nor the projection need preserve Gauss's law. But $\Pi_u$ is independent of $C$ and commutes with $V_{\rm lin}$. Acting on the cutoff, $V_{\rm lin}$ contributes a purely imaginary diagonal matrix element. Hence
\[
 \langle\Pi_u\varphi,V_{\rm lin}\Pi_u\varphi\rangle
 =\operatorname{Re}\langle\Pi_u\varphi,\mathcal Q(C_3)\varphi\rangle .
\]
Replacing $C$ by $D$ gives $-|u|\|\Pi_u\varphi\|^2$. The sum of $\Pi_u$ weighted by any component of the chosen axis has norm $\le1$, bounding the error by $6M_Q\rho\|\varphi\|^2$. Thus $K_C$ costs at least $Z_0(D)+|u|$ per block, up to $10^6(1+M_Q)\rho$ per unit squared norm after summation.

At the commuting field $D$, fill one spin state per retained momentum, weight and generation, choosing the lower level and either spin at a zero. This sea has zero relative momentum and weight. At shifted momentum $l$ both the excitation energy $|l|$ and the lattice wave frequency are bounded below by the chord
\[
 \omega(l)=n\Big(\sum_i|e^{il_i/n}-1|^2\Big)^{1/2}.
\]
The shifted momenta, with reversed signs for holes, sum to $k+u$ modulo $2\pi n$ at total momentum $k$. Chords obey the triangle inequality even across a zone face. Thus the fast excitations cost at least $\omega(k+u)$, and adding the slow cost gives $\omega(k+u)+|u|\ge\omega(k)$.

\paragraph{The vacuum energy favors the identity.}
The term $Z_0(D)$ cancels the length subtraction in Eq.~\eqref{eq:band-sea}, leaving a nonnegative gauge shift. For a strict bound use the sea energy in Eq.~\eqref{eq:spin-sea}. Since each Jacobi factor is positive and minimized at $\pi$, we can restrict the integral to $t\ge1$. For phase $b=\theta+w(D)$ set $z_0=e^{-t}$ and use $f_t(\pi)\ge1-2z_0$. Odd harmonics in $f_t(\pi+b_i)-f_t(\pi)$ contribute positively. Relative to the first, even harmonics cost $\le4z_0^3+16e^{-15}/(1-4e^{-20})<4z_0^3+10^{-5}$ by $1-\cos(mb_i)\le m^2(1-\cos b_i)$. Telescoping the product of the three factors gives $\ge.0412|b|^2$ per weight for $|b_i|\le.01$ since
\[
 \frac{.998}{\pi^2}\int_1^\infty t z_0(1-2z_0)^2
 (.99999-4z_0^3)\,dt>.0412 .
\]
Here $1-\cos b_i\ge.499 b_i^2$ and each integral of $t z_0^k$ is $(k+1)e^{-k}/k^2$. Using $2/\pi^2$ in place of $.499$ gives at least $.008$ times the squared distance to $2\pi\mathbb Z^3$ for arbitrary angles. The $\overline{\mathbf5}$ measures all five eigenangles. Before the center twist these lie in $[-2.6,2.6]$ and sum to zero on each axis, so they cannot all cancel a nontrivial twist to within $.01$ modulo $2\pi$.

Take $s_0=2.9\times10^{-34}$. We need $s_0^2$ large enough to dominate the $n^{-2}$ comparison errors and $s_0$ small enough to control the cubic terms in the interior [Sec.~\ref{sec:spin-c}]. For untwisted $s_0\le |C|\le5s_0$ the angles are small and $\|D\|_{\rm F}^2\ge.49|C|^2$. By tracelessness the sum of squared pair angles in the $\mathbf{10}$ is thrice the fundamental sum. Three generations give $\ge12(.0412)(.49)s_0^2$. Beyond $5s_0$ the antifundamentals alone give $\ge3(.008)(.4)(5s_0)^2$.

Set $e_*=3h$ at $3p$ or zero for unrestricted momentum. The charge and Weyl errors are $<10^{17}n\sqrt q$. We apply the relative wave error of Sec.~\ref{sec:band-c} to the lower bound on the excitation energy, capped at $3h$. Including localization and Eq.~\eqref{eq:band-modulus}, the losses beyond the additive $10^{22}n^{-2}$ in Eq.~\eqref{eq:band-form} are less than another $10^{22}n^{-2}$. Since $3h-\omega(3p)<10^5/n^2$, outside the untwisted ball $|C|<s_0$ we obtain
\begin{align}
 \mathcal H-e_* &\ge .24s_0^2-(2\times10^{22}+10^5)n^{-2}
 >10^{-76}.
 \label{eq:spin-wall}
\end{align}
See Sec.~\ref{sec:sm} for the subgroup center check.

\paragraph{Separating the identity region.}
In Eq.~\eqref{eq:band-chambers} with overlap $.001$, insert sine and cosine cutoffs between $s_0$ and $3s_0$ in the untwisted chamber. Let $\chi$ be the product of the active projector and all interior cutoffs, including the narrower ones below. Write $\psi_e=\sqrt{1-\chi^2}\,\psi$ for the exterior component.

\subsection{States near threshold in the identity region}\label{sec:spin-c}

The holonomy bound confines us near the identity. Here we can isolate the three-fermion threshold at fixed $C$. To resolve the splittings we must also bound the mixing with higher levels as $C$ fluctuates. For $t=|C|\le3s_0$, $c(C)<q$, let $\mathcal F(C)$ sum the hard matter, retained Weyl and harmonic gauge Hamiltonians of Sec.~\ref{sec:band-c} at the actual couplings with both vacuum subtractions.

\paragraph{The three-fermion threshold.}
First fix the total momentum to $3p$. Translation by one period then gives $-1$, requiring odd fermion parity. Gluons cannot neutralize one fermion's center charge. At zero field three shortest momenta summing to $3p$ must all equal $p$. The next shell costs $\pi\sqrt{11}$. Each Weyl matrix changes by $\le10^3t$. Hard matter excitations cost $\ge16.40$ and gauge waves $\ge3$, using the commuting minimum $\ge2n\sin(\pi/n)-10t$ and error $\le10^{50}\cdot30\sqrt q$ [Eq.~\eqref{eq:band-osc-jet}]. Since the fast vacuum energy $E_{\rm f}$ obeys $|E_{\rm f}|<.001$ as shown below and $16.40-.001-3h>.07$, only triples in Eq.~\eqref{eq:spin-wedge} come within $.07$ of $3h$. Retain every center-neutral triple since constant modes can still carry compensating color. For the ground energy, with momentum unrestricted, retain only the fast vacuum.

\paragraph{The effective energy of the constant modes.}
The gap lets us penalize the discarded component while keeping the dynamics within the threshold space. Write $H[w]=\langle w,Hw\rangle$ for quadratic forms. At each $C$, $J(C)$ attaches the hard matter and transverse oscillator vacua and identifies the retained fermion states by their zero-field labels. It maps the slow amplitudes $\xi(C)$ isometrically onto this fast subspace. In flat slice measure, extending by zero in $z$, decompose each unit physical state $\psi$ as
\[
 \begin{gathered}
 \chi\psi=J\xi+\eta,\qquad J^\dagger\eta=0,\\
 \|\psi_e\|^2+\|\xi\|^2+\|\eta\|^2=1 .
 \end{gathered}
\]
With axis 3 along $\hat p$ the linear shifts add to $\mathcal Q(C_3)$. Thus $H_s=K_C+\mathcal Q(C_3)$ for triples and $H_s=K_C$ for the vacuum. The quadratic term $M_2$ combines the vacuum curvature with the second-order shifts of the constituents. We prove
\begin{align}
 (\mathcal H-e_*)[\psi]\ge{}&
 d_e\|\psi_e\|^2+10^{-3}\|\eta\|^2-10^{237}x^2\nonumber\\
 &+(H_s+M_2-R_{\rm err})[\xi] .
 \label{eq:spin-interior}
\end{align}
The exterior penalty $d_e$ is $1.5\cdot10^{-80}$ in vacuum and $3.45\cdot10^{-84}$ for triples. From now on $A$ denotes the non-Abelian part of $C$. For $\mathrm{SU}(5)$ we have $A=C$, $\theta=0$. In the subgroup [Sec.~\ref{sec:sm}] write $C=A+\theta Y$ with color and weak fields $A$, hypercharge generator $Y$ and $t^2=|A|^2+5|\theta|^2/3$. There $H_s$ contains only the two simple factors. Add the hypercharge oscillator $H_b$ separately, including in its potential all terms quadratic in $\theta$ alone, from both the vacuum and any constituents [Sec.~\ref{sec:sm-b}]. Thus $M_2$ contains only $A^2$ and $A\theta$ terms.

A uniform error on this ball would obscure the splittings. We keep the field dependence so that the slow wave function itself limits the error. With $\mathcal K$ the positive kinetic and quartic density of Eq.~\eqref{eq:spin-K}, summed over simple factors with Abelian kinetic energy where present, take
\begin{align}
 R_{\rm err}[\xi]=\int dC\,\big[&
 (10^{30}t^3+B(t)+x^{1.3443})|\xi|^2\nonumber\\
 &+(10^{12}t^2+x^{.687})\mathcal K[\xi]\big],\nonumber\\
 B(t)&=\min\{10^{-7}t^2,10^{262}t^4\}.
 \label{eq:spin-rem}
\end{align}
We first bound the energy of the fast vacuum as $C$ varies. We then estimate the mixing with excited states and the energy corrections within the retained space.

\paragraph{Curvature of the fast vacuum energy.}
The same minimum $E_{\rm f}=\inf\operatorname{spec}\mathcal F$ before global Gauss projection enters both thresholds. Let $Q_{\rm f}$ sum the quadratic terms of the sea [Eq.~\eqref{eq:spin-sea}], transverse vacuum and residual matter energy $F$ [Eq.~\eqref{eq:flat-jets}]. We keep the finite oscillator sum. The $O(n^{-2})$ bound for replacing it by the continuum result is larger than the splittings. Color and cubic symmetry extend each quadratic from diagonal fields, giving $\nu_F\sum_i\operatorname{tr} C_i^2/2$, $|\nu_F|\le10^{-14}$, for $F$ before subgroup restriction. With quartic potential $V_s$ in $K_C$ we will show
\begin{align}
 |E_{\rm f}-Q_{\rm f}|&\le
 \tfrac12 B(t)+10^{27}t^3+x^2+.01x^{.687}V_s .
 \label{eq:spin-sea-local}
\end{align}

First take commuting fields. Along a diagonal ray of unit Frobenius speed the transverse vacuum sum varies by $<250$ through radius $2a_*$, $a_*=10^{-4}$ [Eq.~\eqref{eq:band-sea}, Sec.~\ref{sec:band-c}, $\sum_{m\ne0}|m|^{-4}<43$]. At momentum $l\ne0$ the frequency is analytic and bounded by $2|l|$ on the disk of radius $|l|/2000$. For adjoint shift $b$ the vectors $n(1-\exp[\pm i(l+b)/n])/|l|$ move by $\le.1$, changing their bilinear product from $[4/\pi^2,1]$ by $\le.21$. Evenness and Cauchy's estimate give quartic coefficient $<10^{23}$ and remainder $\le10^{25}t^6$, summing $4\cdot2000^j |l|^{1-j}$ for $j=4,6$ over $\le100$ frequencies per momentum. The centered difference $(-1,16,-30,16,-1)/(12a_*^2)$ bounds the second derivative by $(64\cdot250+160\cdot10^{25}a_*^6)/(12a_*^2)$. Thus the quadratic coefficient is below $10^{13}$ also in the color metric. Adjoint waves are independent of hypercharge.

The antiperiodic sea has nonnegative curvature. On the disk of radius $.01$, $|b_i|<.1$ gives $|f_\tau(\pi+b_i)-1|\le4e^{-.9\tau}$ for $\tau\ge1$. For $\tau\le1$ Poisson summation gives $|f_\tau(\pi+b_i)|\le6\tau^{-1/2}e^{-2/\tau}$. Cauchy's estimate bounds the quadratic and quartic coefficients summed over 45 weights by $10^{16}$. On commuting $D$ we keep the even part of $F$ in Eq.~\eqref{eq:flat-jets}. Its Taylor remainder, the Poisson tail before Eq.~\eqref{eq:flat-minimum} and splitting give
\[
 \begin{aligned}
 |F_{\rm rem}(D)|&=|E_{\rm f}(D)-Q_{\rm f}(D)|\le10^{24}|D|^4\\
 &+\min(10^{-14}|D|^2,10^{251}|D|^4)+10^{-990} .
 \end{aligned}
\]

Commuting fields would miss a term $i\operatorname{tr}(C_1[C_2,C_3])$. The antiunitary $\Theta$ of Sec.~\ref{sec:matter-a} excludes it. It exchanges creation at $j$ with annihilation at $-j$, intertwining the same color rotations by antilinearity, with unit determinant on filled blocks. Reversing each step in path order sends $C$ to $-C$. The empty and filled Weyl restrictions agree by zero spin trace and vanishing mixed terms. Time reversal $\mathcal T_{\rm rev}$ conjugates links in path order, sending $C$ to $-C^{\mathsf T}$. Both preserve the link metric and plaquette energy. Thus $F_{\rm rem}=E_{\rm f}-Q_{\rm f}$ is invariant under inversion and transpose, justifying the even part above.

A uniform fourth derivative bound is too large to use directly on $C$. We use it only for terms controlled by commutators, which already cost magnetic energy. The other terms can be recovered from commuting fields. Diagonalize a nearest commuting $D$, working within each simple factor and leaving hypercharge unchanged for the subgroup. Then $U=C-D$ has zero diagonal and $s=\|U\|_{\rm F}\le30\sqrt{c(C)}$. On the segment from $D$ to $C$ and on commuting triples through radius $4t$, Eqs.~\eqref{eq:band-jet} and~\eqref{eq:band-osc-jet} bound fourth derivatives by $M_4=10^{537}$ in Frobenius coordinates, including the Weyl sum and polarization $4^4/4!$. Write $d_{ab}=D_{aa}-D_{bb}$ and $u_{ab}=U_{ab}$ as spatial vectors. Stationarity under both rotations mixing colors $a,b$ gives $d_{ab}\cdot u_{ab}=0$. Expanding the commutators gives $|d_{ab}|\,|u_{ab}|=|d_{ab}\wedge u_{ab}|\le c(C)+10s^2$.

Expand $F_{\rm rem}$ in $U$ through cubic order. Invariance under diagonal phases allows only pairs $ab,ba$ and triangles $ab,bc,ca$. For pairs, transpose separates real and imaginary parts. Their Hessians are even under $D_{aa}\leftrightarrow D_{bb}$, so replacing both vectors by their mean costs $\le16M_4|d_{ab}|^2|u_{ab}|^2$. Each direction then diagonalizes by a two-color rotation. Taking a centered second difference in each such direction, with step $s$ for a unit Frobenius vector, thus uses commuting values with error in the quadratic term $\le4M_4s^4$.

For triangles, averaging the three diagonal vectors costs $\le24M_4\max|d_{ab}|$ times the product of edge lengths $|u_{ab}|$. Pair the largest difference with its own edge as above. At the mean, for fixed spatial directions, the invariant trilinear form on traceless matrices $B_j$ supported on those three colors is proportional to $\operatorname{tr}[B_1(B_2B_3+B_3B_2)]/2$. After diagonalizing one color, phases pair opposite roots in the others and transpose removes the antisymmetric combination. This gives color symmetry. On diagonal arguments permutations and tracelessness leave only the entrywise triple sum, giving the formula by polarization.

We evaluate the coefficient on three copies of $\operatorname{diag}(1,1,-2)/\sqrt6$, of cubic trace $-1/\sqrt6$. Mixed third differences with shifts $\pm s/2$ in each direction use eight commuting values divided by $s^3$, with error $\le3sM_4/4$ by averaging increments. The lengths of the real and imaginary coefficients sum to at most $\sqrt2$ times each edge norm. Thus after averaging, each triangle costs $\le60$ times the supremum of $|F_{\rm rem}|$ on commuting triples through $4t$ plus $10M_4s^4$. At $s=0$ no differences are needed. Summing $\le10$ pairs and $\le10$ triangles with the Taylor remainder gives $10^3$ times this supremum plus $10^{12}M_4 c(C)^2$. Since $c(C)^2\le x^2V_s$ and $10^{549}x^{2-.687}<.01$, this proves Eq.~\eqref{eq:spin-sea-local}. Using $c(C)<q$ also gives $|E_{\rm f}|<.001$.

\paragraph{The retained states and their energy shifts.}
We now follow the retained states as $C$ varies. To construct $J$, transport the hard vacuum radially and use the positive normalized Gaussian. For each Weyl energy sign at momentum $l$ let $\Pi_0,\Pi$ project at zero field and $C$. The isometry $\Pi\Pi_0(\Pi_0\Pi\Pi_0)^{-1/2}$ has derivative bounds $10^{12}|l|^{-j}$ for $j=1,2,3$ by resolvent circles of radius $|l|/2$ about $\pm|l|$. Thus $J$ is equivariant. The splitting error is smaller than the gap and preserves the vacuum labels at zero.

For a particle in $R$ let $V=-\sigma_i C_i^\alpha t^\alpha_R$, with $P_\pm$ projecting onto the unperturbed levels at $p$. Only transverse spin matrices mix them, giving second-order shift $P_+VP_-VP_+/(2h)$. A hole at $p$ removes a negative level at $-p$, giving minus the transpose of its shift. The two minus signs, from removing the level and from its energy denominator, cancel at second order. These corrections plus $Q_{\rm f}$ give $M_2$ after separating $H_b$. The resolvents bound the cubic remainder by $10^{20}t^3$. Since $\|V\|\le10^3t$, spin terms quadratic in $A$ cost $\le3\cdot10^6|A|^2$, mixed terms $\le10^8|A|\,|\theta|$. Vacuum curvature in $A$ is $\ge-10^{13}|A|^2$. Thus $|M_2|\le10^{21}(|A|^2+|A|\,|\theta|)$.

The slow kinetic term differentiates $J$ across and within the retained subspace, giving
\[
 \begin{aligned}
 \|(1-JJ^\dagger)\partial J\|&\le10^{118},\\
 \|J^\dagger\partial J\|&\le\min(10^{236}t,10^{390}t^2+10^{105}t).
 \end{aligned}
\]
For the hard vacuum, Eq.~\eqref{eq:band-jet} bounds the orthogonal derivative by $2\cdot10^{112}$. In the radial basis its Berry connection integrates the radial contraction of $\operatorname{tr}\Pi[\partial_i\Pi,\partial_j\Pi]$ for the hard projector. Under $\Theta$ the curvature changes sign while both field derivatives reverse, so the curvature vanishes at zero. Its derivative contains three first derivatives or a first and a second derivative of $\Pi$, of respective directional ranks $\le2,4$ by the rank-one formula. This gives both bounds including polarization and 72 directions. For Weyl modes opposite signs change excitation number, and within each sign the connection vanishes at zero. The resolvents give $<10^{105}$ for derivative and connection coefficient. The real Gaussian has zero connection and squared derivative $\operatorname{tr}[(T^{-1}\partial T)^2]/8$ for precision $T=K_z^{-1/2} S K_z^{-1/2}$. Section~\ref{sec:band-c} gives $n\|\partial T_l\|\le10^{78}$, $\|T_l^{-1}\|\le24n/|l|$. Thus $\sum_{l\ne0}|l|^{-2}\le26n$ gives norm $\le10^{90}\sqrt n$, also with taper.

\paragraph{Errors measured from the oscillator vacuum.}
Terms linear in the transverse fluctuation $z$ have zero expectation in the common oscillator vacuum. To estimate mixing without paying its extensive zero-point energy, write $K_C=T_C+V_s$ with kinetic term $T_C$ and set
\[
 \begin{aligned}
 \mathcal H&=\widetilde T_C+\widetilde V_s+\mathcal F+\Delta,\\
 \|w\|_E^2&=(1+\widetilde T_C+O_c)[w],\quad
 \|\xi\|_s^2=(1+T_C)[\xi].
 \end{aligned}
\]
Tildes denote exact constant-link terms at $z=0$ and $O_c$ measures transverse excitation energy. The bounds on $\eta$ will use the excitation norm $\|\cdot\|_E$ even though $\eta$ need no longer have bounded support in $z$. In the remainder $\Delta$, including the matter splitting error, taper both arguments linearly between $|z|=n^{3.29}$ and $n^{3.3}$ without changing the localized form. For Gaussian $g_C$, covariance $\Sigma=(2T)^{-1}$ and $a_z=\partial_z+Tz$,
\[
 O_c[w]=\tfrac n2\|K_z^{1/2}a_zw\|^2,\qquad a_zg_C=0 .
\]
Since $n\max_{\ell=(j,i)}\|C_i/n+xz_\ell\|_{\rm F}<10^{-30}$, the slice differential $\mathsf J$ ($J$ in Sec.~\ref{sec:band-c}) differs from an isometry by $<10^{-25}$. Thus $K_z\ge.005$, $\|G_z\|\le.061$. From $nS_{2\pi k}\ge.01|2\pi k|$ we get $\|\Sigma_k\|\le.51n/|k|_\infty$ off zero. Extending by zero off transverse modes and summing $\le26j^2$ labels per shell $j$ gives link variances $<1000$.

\paragraph{Terms containing a discarded state.}
The fast gap controls mixing with $\eta$. Integrating by parts against $a_z$ as in Sec.~\ref{sec:band-c} gives $|\Delta[\eta]|\le10^{-6}\|\eta\|_E^2$. Combining $\mathcal F\ge O_c-.01$ with weight $.0031$ and $\mathcal F-e_*\ge.07$ on the discarded fast space with the remaining weight at fixed momentum and total center charge (off the fast vacuum in the unrestricted comparison) leaves at least $.001\|\eta\|^2+.003\|\eta\|_E^2$ including kinetic energy and diagonal error. The first term supplies Eq.~\eqref{eq:spin-interior}. We spend the second to bound the cross terms.

First bound mixing of order $x^2$ and higher, counting the orbit derivative $xQ_0$ of Sec.~\ref{sec:band-c} as first order and leaving $\mathcal D=(x\partial_C/\sqrt n,\partial_z)$ intact. For supported $w$ of unit $E$ norm, the oscillator number is $\le100O_c$, so $\|\,|z|w\|^2\le2\operatorname{tr}\Sigma+400\|\Sigma\|<10^9 n^3$. Commuting $a_z$ through $z_i$ gives $\sum_i O_c[z_iw]\le n\operatorname{tr}K_z+2n^{6.6}O_c[w]$. Applying the coordinate bound again gives $\|\,|z|^2w\|^2\le10^{10}n^{7.6}$, hence $\|\,|z|\mathcal D w\|\le10^{15}n^{3.8}$ by $\|T\|<10^6$ and support.

For $d_n=\log_{10}n$ each exponent $a$ bounds one cross term by $10^{a+22}x^2\|\xi\|_s\|\eta\|_E$, allowing $10^{22}$ for basis, cutoffs, sums and polarization.
\[
\begin{array}{lr}
 \text{Metric second variation, magnetic tail}&38+8.6d_n\\
 \text{Metric variation times orbit derivative}&144+7.3d_n\\
 \text{Orbit square}&206+6d_n\\
 \text{Measure}&60+5.5d_n\\
 \text{Matter beyond first order}&300+4.2d_n .
\end{array}
\]
Differentiating the inverse metric with the row bound 100 on $D_0$ gives $10^3|z|,10^8|z|^2$ for its derivatives. The orbit derivative costs $10^{126}n^{5/2}$ in general and $10^{80}n^{5/2}$ on retained states as shown below. Averaging fourth powers on four links bounds the plaquette remainder by $10^{28}n|z|^4$. The Jacobian estimate follows below. The last row uses the matter remainder $\le10^{300} n|z|^2$ [Sec.~\ref{sec:band-c}] and $\|\,|z|w\|\le n^{1.6}$. Since every entry obeys $a+22<1.26\log_{10}(1/x)$, the bound is $\le x^{.74}\|\xi\|_s\|\eta\|_E$.

\paragraph{Charge fluctuations in a retained state.}
Let $v$ be the matter derivative in $xz$ at zero, in lattice units. The transverse covariance $\Sigma$ weights the coupling $v$ most heavily at small wave number, as does the inverse difference $D_0$ for the orbit charge. We bound these harmonics first. With unitary site Fourier normalization, the derivative $j_k$ of a straight hop along harmonic $k\ne0$ shifts each fermion momentum to one other. In the axial shift eigenbasis its divided difference costs $\le\pi/2$ by arc to chord comparison. Thus $\|j_k\|<10^4 n^{-3/2}$ including representation speed 4, norm conversion $\sqrt{15}$ and three blocks.

For $J_k=d\Gamma(j_k)$ and matter Hamiltonian $H_m$ in box units, $\langle[J_k^\dagger,[H_m,J_k]]\rangle$ in its vacuum sums the excitation energies weighted by squared matrix elements of $J_k,J_k^\dagger$. Before splitting, hopping contributes $<4\cdot360\cdot100\cdot10^8 n$. Other densities are at most quadratic in coarse fermions with strength $<10^{-33}$ per cell. Double commutation with either Hermitian part costs $\le24\|j_k\|^2$ times their norm by Bernstein at frequencies $\le2\|j_k\|$ [Sec.~\ref{sec:band-c}]. Splitting changes the moment by $<1$ since $4(360\cdot10^4 n^3)^2x^8<1$. The hard part has zero mean by translation symmetry and excitation cost $\ge1$. Removing and restoring terms involving soft modes costs $\le4\cdot360\cdot121^3\|j_k\|$ by rank. Thus $\|J_kw\|\le10^8\sqrt n$ on retained unit vectors $w$. The $\mathrm L$ charge commutes with the other densities, giving $10^4\sqrt n$ from one-body norm $4n^{-3/2}$. Weighting by covariance or inverse difference and summing squares gives norms $10^{10}n^2,10^6n^2$, respectively.

For other link variations and site charges start at the nearest commuting $D$. Each nonzero harmonic on a retained column at $D$ has norm $\le10^{36}$ by the centered estimate of Sec.~\ref{sec:band-c}. The marked link contributes the same phase to both commutator terms and Fourier normalization cancels the square root of the volume. Site charges enter only once.

For the displacement $d=\|C-D\|_{\rm F}$ of Sec.~\ref{sec:band-c}, the vacuum change contributes at most $2.05\cdot1.25\cdot10^{166}n^{-2}d (10^{36}n^{3/2}+2\cdot10^{232}d)$ in root mean square over translates before direction and placement factors. This uses the charge array bound of Sec.~\ref{sec:band-c} on the reduced inverse. Telescoping paths from their initial product puts the varied generator next to the input or insertion. Bounding the next charge in full gives relative change $\le10^{178}(d/n+xn^{3.3})$ including both orders. Thus $d\le10^{-207}$ costs $<10^{-23}$ even with two factors 16. Otherwise $d<4\cdot10^{-159}$ gives $10^{35}$, so $10^{36}$ suffices at either endpoint.

For $d\le10^{-207}$ the local charge at $D$ has root mean square $\le10^{14}$. We weight centered squares by $(n/|k|_\infty)^2$, using individual harmonics below $n/10^{15}$ and Parseval above. The sum is $\le72(26\cdot10^{72-15}+10^{28+30})n^3$. The displacement adds $\le9\cdot10^{-23} n^{5/2}$ in norm. Thus on retained unit matter vectors $w$,
\begin{equation}
 \begin{aligned}
 \|\Sigma v w\|&\le10^{32}n^{3/2}+10^{10}n^2,\\
 \|Q_0w\|&\le10^{32}n^{3/2}.
 \end{aligned}
 \label{eq:spin-centered}
\end{equation}
For larger displacements use $10^{37}n^{5/2}$ for both by the full multipliers.

\paragraph{Mixing with the discarded states.}
The charge bounds control mixing linear in $x$. Against $g_C w$, integration by parts leaves only $a_z$ acting on $\eta$ and cutoff derivatives. Apart from $x$, each matter cross term costs $\le22\sqrt n\|\Sigma v w\|\|\eta\|_E$ by $K_z\ge.005$. In the orbit cross term at $z=0$, skewness and commutation with $Tz$ let us replace $\partial_z$ by $a_z$ and move the charge onto $w$. Cauchy--Schwarz in $G_0$ gives $.4\sqrt n\|Q_0w\|\|\eta\|_E$ for both terms together, including cutoff derivatives $\le4n^{-1.6}$.

The magnetic cubic has norm $\le10^9 n^{5/2}$ before the factor $x$. Contractions within a triple vanish since summing translates forces the remaining momentum to zero. For $f_k=.51n/|k|_\infty$ off zero, Wick's six cross pairings give $\le6n^{-3}\|f\|_1\|f\|_2^2$ by convolution, times the squared coefficient norm. Here $\|f\|_1\le4\cdot.51 n^3$, $\|f\|_2^2\le13\cdot.51^2 n^3$. For each of $24^3$ entries the absolute coefficient sum before $n$ is $\le3\cdot45\cdot(17/12)\,4^3\,4^3/6$ including subgroup weights. Together these terms contribute at most $x(10^{36}n^2\|\xi\| +10^{40}n^3\|{\bf1}_{d>10^{-207}}\xi\|)\|\eta\|_E$.

The first slice metric variation vanishes at $C=0$ by slice-orbit orthogonality and skewness of the exponential variation, which commutes with group weights. Set $b_z=n\max_\ell|z_\ell|$. By the exponential integral and $\|D_0\|\le n/4$, derivatives of $\mathsf J$ along a unit constant displacement and along $z$ cost $3,3b_z$ with mixed derivative $\le b_z$. Hence
$\|G'_{\rm slice}[z]\|\le .061(6\cdot1.001^2\cdot9+2\cdot1.001)t b_z<4t b_z$.
Restoring the zero point gives $\|\mathcal D\eta\|\le10^5n^{3/2}\|\eta\|_E$. Gaussian fourth moments give $\|b_z\mathcal D J\xi\|\le10^8n^{5/2}\|\xi\|_s$. Indeed $Tz$ has covariance norm $<10^5$, the maximum link length has fourth moment $<10^{15}$ by a union bound over $72n^3$ components of variance $\le1000$, and $xn^{3.3}\|\partial_C J\|<1$. Mixing thus costs $10^{19}xn^5t$ times local norms. Absorbing $.0001\|\eta\|_E^2$ leaves $yt^2$ with $y=10^{63}x^2n^{10}<.01x^{.687}$ and $yt^2\le t^3+y^3<t^3+.01x^{1.3447}$.

For slow kinetic mixing we differentiate $J^\dagger\eta=0$. Both cross terms together cost $\le28800\cdot10^{118}x\|\xi\|_s\|\eta\|_E$. Allowing $.0001\|\eta\|_E^2$ leaves $<10^{260}x^2\|\xi\|_s^2$, including the positive derivative square on trials. Within the retained space, allowing $.001x^{.687} T_C$ for the Berry connection leaves the lesser of $10^{-65}t^2$ and $x^{1.313}(10^{794}t^4+10^{224}t^2)$, below $.01B(t)+x^2$ by completing a square. Constant metric and plaquette corrections are relatively $\le10^6t^2/n^2$ by the exponential series, factoring out the plaquette commutator and using skewness of its first correction.

\paragraph{Electric energy in the retained space.}
We turn from mixing to direct expectations on $J\xi$, factoring out $x^2$. A first metric variation is odd in $z$. It survives when paired with one transverse and one slow derivative, since just the transverse derivative reverses Gaussian parity. Write $A_J=\mathsf J^{-1}$, $G=G_0$ at zero fluctuation, with primes differentiating link logarithms along $z$. For a unit constant direction $s_i$ let $B_i z$ be the transverse projection of $G'[z]s_i$, $\beta_i=\operatorname{tr} B_i$, $Z_i=(B_i z)\cdot\partial_z$. Then $G'=-A_J\mathsf J'G-G(\mathsf J')^{\mathsf T}A_J^{\mathsf T}$. Constant unit vectors have entries $\le n^{-3/2}$ and no orbit component. For unit $z$, $\mathsf J'$ on them costs $5n^{-3/2}$ and its transpose $5(1+\sqrt3 n/4)n^{-3/2}$ including the orbit. A derivative $\partial_i$ in $C$ preserves translations, costs $4,1$ on $A_J,G$ and multiplies the bounds on $\mathsf J'$ by $5/n$. Thus $\sqrt n\|B_i\|\le.2$, $\sqrt n\|\partial_i B_i\|\le10$.

Writing $\zeta$ for the tapered Gaussian, integration by parts gives $\langle \zeta,Z_i \zeta\rangle=-\beta_i\|\zeta\|^2/2$. Integrating next in $C$ cancels the derivative of $\|\zeta\|^2$, leaving as coefficient of $|\xi|^2$
\[
 \sqrt n\sum_i\big[
 (\partial_i\beta_i)\|\zeta\|^2/4+
 \langle\partial_i \zeta,(Z_i+\beta_i/2)\zeta\rangle\big].
\]
Wick contraction using $\|T^{1/2}B_iT^{-1/2}\|_{\rm F}$ and the cutoff derivative gives $\|(Z_i+\beta_i/2)\zeta\|\le10^5 n^{3/2}$. With $\|\partial_i \zeta\|\le10^{90}\sqrt n$ the total is $<10^{106}n^{5/2}$.

For the Jacobian evaluate $A_J,G$ at the actual links. The derivative $b$ of Sec.~\ref{sec:band-c} adds $n(\operatorname{div}(G_{\rm slice} b)+b^{\mathsf T}G b)/2$ by parts. Skewness removes the orbit cross term. The pointwise cost is $\le10^{20}n^5$. In $m\le72n^3$ ambient coordinates each derivative $\mathsf J_i$ has one output link, rank $\le24$ and norm $\le505$, with $\|\mathsf J_{ij}\|\le2525$ on the same link and zero otherwise. The slice projection of $h_i=\operatorname{tr}(A_J\mathsf J_i)/2$, $|h_i|<10^4$, gives $b$. In contracting $2\partial_j h_i$ with the projected metric, $\mathsf J_{ij}$ contributes $\le24$ entries per row. For $-\operatorname{tr}(A_J\mathsf J_j A_J\mathsf J_i)$ diagonalize the weight and use $\|G\|\sum_i\|A_J\mathsf J_i\|_{\rm F}^2$. Together these cost $<10^7m$. For the metric derivative use Cauchy--Schwarz with $\sum_i\|\mathsf J_i G b\|^2\le10^{12}n^2m$ by $\|D_0\|\le n/4$ and $\sum_i\|\mathsf J_i^{\mathsf T}A_J^{\mathsf T}b\|^2\le10^{16}m$ by single-link output.

In $\mathcal D J\xi$ separate the Gaussian derivative $P_g=-Tz$ multiplying the state from slow and cutoff derivatives $U$. In units of $\|\xi\|_s$, $\|P_g\|_2\le10^5n^{3/2}$, $\|U\|_2\le10^{11}$ and $\|\,|z|U\|_2\le10^{11}n^{1.1}$ by the Gaussian second moment and $xn^{3.3}\|\partial_C J\|<1$. For $L_j=A_J\mathsf J^{(j)}[z,\ldots,z]$ Wick contraction gives
\[
 \|L_j^{\mathsf T}P_g\|_2+\|L_j G P_g\|_2
 \le\begin{cases}10^{17}n^{3/2},&j=1,\\
                  10^{21}n^{5/2},&j=2.\end{cases}
\]
The arrays $A_J^{\mathsf T}P_g,GP_g$ have covariance norm $<10^5$. A preceding $D_0$ costs 100 per row. For $j=1$ a following $D_0$ removes the constant mean of each product. Its centered covariance has norm $\le2\cdot1000\cdot10^5$ by the two Wick contractions and Cauchy--Schwarz. For $j=2$ we allow $n$ for the final inverse. The bounds use coefficient sums $72^3\cdot2\cdot8$, $72^4\cdot2\cdot25$, respectively, three and fifteen pairings and link variance $1000$.

These estimates control the second metric variation
\[
 G''=2L_1^2G+2G(L_1^{\mathsf T})^2+2L_1 G L_1^{\mathsf T}
 -L_2 G-G L_2^{\mathsf T}.
\]
We put first derivatives on opposite states and second derivatives on the Gaussian. Including $n/2$ gives $10^{40}n^4+10^{31}n^5$. The first metric variation times the orbit derivative and the orbit square cost $\le10^{66}n^4$ by Eq.~\eqref{eq:spin-centered}. For $d>10^{-207}$ Cauchy--Schwarz gives coefficients $10^{40}n^4$ on the differentiated state and $10^{76}n^6$ on its norm. Higher terms in the inverse series cost $<10^{160}$ using $\|\,|z|\mathcal D J\xi\|\le10^{11}n^3\|\xi\|_s$, $n^{3.3}$ for the extra field and $10^{37}n^{5/2}$ on the orbit. Indeed $x(10^{47}n^{10.3}+10^{73}n^{9.8}+10^{99}n^{9.3})<10^{160}$.

\paragraph{Matter energy in the retained space.}
Matter couples to $z$ through link transport $R$. For a density $O=R O_0 R^\dagger$ write $\mathcal L=R^\prime R^\dagger$ along $z$. Thus $O''=[\mathcal L',O]+[\mathcal L,[\mathcal L,O]]$. Put one $\mathcal L$ on each state in the double commutator. The translated charge array on input or normalized insertion has norm $\le p_a n^{3/2}$ by Eq.~\eqref{eq:spin-centered} and its proof, with $p_a=10^{15}$ including transported directions, or $10^{36}$ for $d>10^{-207}$.

Along one straight segment the variance grows at most linearly in the length. Indeed fixing longitudinal momentum bounds the covariance on a straight line by $.51n^{-1}(1+\sum_{j=1}^{n/2}8j/j)<3$. For a path of length $l$, Cauchy--Schwarz over three segments and 24 color components gives Gaussian mean square $\le216l p_a^2 n^3$. For the core we sum norms over $\le(2h_p+1)^3$ paths, $h_p=1.21\cdot10^9+11$, then square. Using the tighter count of total length, $4a_c\sum l\le.3332$ for $a_c=236001\delta$ [Sec.~\ref{sec:band-c}], each placement costs $\le.3332(2h_p+1)^3\cdot216 p_a^2n^3$. Lie brackets in $\mathcal L'$ contain one charge. Differentiating the exponential integral and preceding transport costs 100 per pair on the same path. With $\sum l^2\le3h_p\sum l$ this gives $\le.3332\cdot3h_p\cdot100\cdot24^2\cdot1000p_a n^3$ per placement.

Cubic terms vanish by parity in $z$. Unrestricted path counts, $21q_b$ per generator and fourth moment $3\cdot1000^2$ bound the fourth-order remainder per center after extracting $x^2$ by $10^{30}(10^{-37+152}+10^{-450+464})q_b^4 x^2<10^{-100}$. The quadratic tail costs $\le10^{15-450+232}(21q_b)^2<10^{49}$. Straight hop coefficients $u_r$ at offset $r$ satisfy $\sum_r r^2|u_r|<10^{46}$ by $\mathcal F_\alpha<10^{25}$ from $P_0$ in Sec.~\ref{sec:matter-b} and $\sup r^2e^{-\alpha\sqrt r}<10^{21}$. Spin, color and placements cost $<10^{12}$ times this moment times link variance per center. Including the box factor and plaquette fourth moments gives $<10^{66}n^4$ for smaller displacements and $10^{168}n^4$ elsewhere.

Combining the electric, magnetic and matter terms, we absorb linear and higher mixing into $.0015\|\eta\|_E^2$ and $.0001\|\eta\|_E^2$, respectively. Higher mixing leaves $<10^{30}x^{1.48}\|\xi\|_s^2$. After factoring out $x^2$, the direct and squared linear errors sum to at most $10^{75}n^4+10^{31}n^5+10^{106}n^{5/2}+10^{260}+10^{161}<10^{274}$. On $d>10^{-207}$ the extra $10^{385}x^2$ is below $10^{-20}x^{.687}V_s$ since $d\le30\sqrt{c(C)}$ implies $V_s>10^{-844}x^{-2}$. Apart from explicit $t$ dependence, fluctuations thus cost at most $x^{1.3447}$ on the squared norm and $.02x^{.687}$ on the positive kinetic and quartic energy.

\paragraph{Upper bound from trial states.}
For the reverse bound we lift equivariant amplitudes supported on $|A|\le x^{.55}$ and, where present, $|\theta|\le x^{.4}$. Taper $J\xi$ linearly between $|z|=n^{1.6}$ and $2n^{1.6}$. The plaquette displacement norm is $<9xn^{1.6}$ by the product rule and line holonomies lie within $10(t+x\sqrt n\,|z|)$ of identity, inside the untwisted inner cutoff. Since $\operatorname{tr}\Sigma<8640n^3$ and $\|\Sigma\|\le.51n$, the Gaussian determinant at $\lambda=.39n^{-1.16}$ gives $\log\langle e^{\lambda |z|^2}\rangle\le\lambda\operatorname{tr}\Sigma/(1-2\lambda\|\Sigma\|)<2.16n^2$. Weighted tails with one derivative cost $<e^{-10n^2}$, losing $<x^{100}$ in relative norm and $<x^{100}\|\xi\|_s^2$ in energy. Thus
\[
 (\mathcal H-e_*)[\psi_{\rm trial}]
 \le (H_s+M_2+R_{\rm err})[\xi],
\]
again adding $H_b$ in the subgroup.

\paragraph{Completing the localization.}
The slow Hamiltonians confine their own fields. This allows us to narrow the identity region without losing low levels. On $t\le3s_0$, $H_b\ge.4|\theta|^2$ [Sec.~\ref{sec:sm}] and $H_s\ge.1|A|$ [Sec.~\ref{sec:spin-matrix-gap}]. The positive matrix energy is $\le10001H_s$ since the linear coupling costs $\le10^3|A|$. Mixed and simple quadratic losses are below $10^{-10}H_s$. The cubic, $B(t)$ and weighted kinetic errors total $<.03(H_s+H_b)$ since $t^3\le4(|A|^3+|\theta|^3)$ bounds the angular cubic by $12\cdot10^{30}s_0H_b/.4$.

We use sine and cosine cutoffs on $|A|$ and, where present, $|\theta|$, between one and two times the radii
\[
\begin{array}{c|cc}
 & |A| & |\theta|\\ \hline
\text{vacuum} & 2\times10^{-79} & 2.4\times10^{-40}\\
\text{triple} & 46\times10^{-84} & 3.4\times10^{-42}
\end{array}
\]
respectively. Outside, $.76$ of either lower bound suffices for $d_e$. Earlier partitions cost $\le2\cdot10^{116}x^2$ plus an exponentially small tail after absorption in the rough region. The new cutoffs act on physical states and cost $\le10^6 x^2$ times the sum of squared slopes since constant derivatives bring $1/\sqrt n$ in the slice metric. This proves Eq.~\eqref{eq:spin-interior}.

\subsection{The gap of the constant gauge modes}\label{sec:spin-matrix-gap}

A colored triple can satisfy Gauss's law if the constant gauge modes carry the opposite charge. We must show that this costs energy even after including the linear coupling to $C$. In Eq.~\eqref{eq:spin-K} kinetic and quartic energies balance at $|C|\sim g^{2/3}$, precisely where the linear term is equally important. For $\mathrm{SU}(N_{\rm c})$ with coupling $g_{0N_{\rm c}}$ define
\begin{equation}
 \begin{gathered}
 \lambda_{N_{\rm c}}=(N_{\rm c} g_{0N_{\rm c}}^2)^{1/3},\quad C_i=\lambda_{N_{\rm c}} X_i/\sqrt{N_{\rm c}},\\
 \{U,V\}=i[U,V]/\sqrt{N_{\rm c}} .
 \end{gathered}
 \label{eq:spin-scale}
\end{equation}
Here $\{\,,\,\}$ is a rescaled Lie bracket. We treat $N_{\rm c}=5$ and, for Sec.~\ref{sec:sm}, $N_{\rm c}=2,3$.

Resolve $X=(Y_1,Y_2,Z)$ into $Y=(Y_1,Y_2)$ transverse to $\hat p$ and $Z$ along it. Write $r=|X|$, $\Pi_j=-i\partial_{X_j}$, $d=N_{\rm c}^2-1$, $D=3d$. On physical amplitudes Gauss's law replaces the charge of the triple by a generator acting on the matrices, as in Eq.~\eqref{eq:spin-squares}. In units of $\lambda_{N_{\rm c}}$ the vacuum and triple operators are
\begin{align}
 H_{N_{\rm c}}&=\tfrac12\left[-\Delta_X+
       \sum_{i<j}|\{X_i,X_j\}|^2\right],\nonumber\\
 H_{\rm lin}&=H_{N_{\rm c}}+\sum_{j=1,2}\{Z,Y_j\}\cdot\Pi_j .
 \label{eq:spin-matrix}
\end{align}
The linear term generates color rotations along $Z$ and vanishes on matrix singlets. On $L^2(\mathbb R^D)$ we prove that both operators have the same unique ground state $\phi$, a singlet, and gap $>e^{-140}$. This will suffice since even $e^{-140}\lambda_{N_{\rm c}}$ is much larger than the width of our $O(x)$ energy window.

\paragraph{Confinement of the matrix variables.}
The quartic potential vanishes along commuting directions. Fluctuations transverse to these directions cost zero-point energy and confine the matrices, as in L\"uscher's proof of discreteness~\cite{LusBox}, Sec.~5 and Appendix~D. To bound this energy we first sum the oscillator frequencies for a single background matrix. For $|U|=1$ the singular values of $V\mapsto\{U,V\}$ are absolute eigenvalue differences divided by $\sqrt{N_{\rm c}}$, each $\le b=1/\sqrt{N_{\rm c}}$. Their sum is $\ge a=\sqrt{2(N_{\rm c}-1)}$. Indeed this trace norm is linear on ordered spectra. Decompose any such traceless spectrum into positive multiples of ordered two-level spectra. For unit length and multiplicities $j,N_{\rm c}-j$ the sum is $\sqrt{2j(N_{\rm c}-j)}\ge a$, so the triangle inequality suffices.

Split each interaction equally between its two matrices. Holding the other matrices fixed gives an oscillator in $X_i$. Concavity of the trace square root on squared frequency matrices with weights proportional to $|X_j|^2$ bounds its zero-point energy below by
$\tfrac12\sqrt{N_{\rm c}-1}\,(\sum_{j\ne i}|X_j|^2)^{1/2}$.
Sum over $i$ and average over spatial axes. At fixed $r$ the average is concave in the Gram matrix $(X_i\cdot X_j)$ of trace $r^2$, so a rank-one matrix minimizes it. The mean transverse length is then $r\int_{-1}^1\sqrt{1-u^2}\,du/2=\pi r/4$. Thus
\[
 H_{N_{\rm c}}\ge c r,\qquad c=3\pi\sqrt{N_{\rm c}-1}/8 .
\]

Confinement and heat kernel positivity give a unique positive ground state $\phi$ of energy $E$, invariant under rotations and color. The trial function $e^{-r^2/2}$ gives $E\le E_{\rm G}=3D/8$ from kinetic energy $D/4$ and $\langle|\{X_i,X_j\}|^2\rangle=d/4$ by the adjoint Casimir.

\paragraph{Including the coupling to the triple.}
The shifted momenta $\Pi_j+\{Z,Y_j\}$ in Eq.~\eqref{eq:spin-squares} still confine $Z$. At fixed $Z$ in each skew two-plane of $V\mapsto\{Z,V\}$ their squared sum bounds the absolute commutator, twice the singular value. Each transverse matrix contributes at least half the trace norm, giving $H_{\rm lin}\ge a|Z|$.

For $Y$ we compare with a singlet. Discarding the phase directly could spoil cancellations in the shifted momenta. Fourier transforming $Z$ to $P_Z$ first turns them into $-i(\partial_{Y_j}-\{\partial_{P_Z},Y_j\})$, with real vector fields. The other terms in the energy are now multiplication by a real potential. Taking the modulus of the transformed wave function cannot increase the kinetic energy. Neither can replacing this modulus by its root mean square over color rotations, by Cauchy--Schwarz and color invariance. Both steps preserve norm and $\langle|Y|\rangle$. On the resulting singlet the Hamiltonians agree, so $H_{\rm lin}\ge E$ with equality on $\phi$, and $H_{\rm lin}\ge c|Y|$. These tail bounds and local compactness give discrete spectrum.

To justify these operations start with Schwartz functions in the partial Fourier representation. Taking the modulus, averaging in root mean square and multiplying the phase below preserve square integrability of first derivatives with polynomial weights, by Cauchy--Schwarz or the Lipschitz chain rule. Cutoff and smoothing then give approximation in the transformed form norm. For singlets we can average the approximants over color. Continuity in $L^2$ and lower semicontinuity extend the bounds to the form domain.

\paragraph{A quantitative gap for nonsinglets.}
A colored state very close to $E$ would let us produce a large charge at little cost. Confinement limits the charge possible at low energy. The center acts trivially on matrices, so each nonsinglet multiplet has a nonzero root lattice weight, a traceless integer tuple of length $\ge\sqrt2$. Thus for some unit $U$ the charge $\sum_i\{U,X_i\}\cdot\Pi_i$ has eigenvalue $q\ge b$. In Fourier variables the Lipschitz map $\rho e^{i\theta}\mapsto\rho e^{im\theta}$ multiplies this charge by any integer $m\ge1$, since color rotations act by rotating the arguments of the wave function. For a normalized joint eigenfunction of energy $E+\delta_{\rm col}$ only the squared phase gradients weighted by $\rho^2$ grow, since the derivative fields are real. The modulus costs at least $E$, giving trial energy $\le E+m^2\delta_{\rm col}$.

We now bound the charge possible at energy $\varepsilon\le B=1.2E_{\rm G}$. For a normalized joint eigenstate $\psi$ in the original variables take $f=\min(s,R_0)$ with $(s,k)=(|Y|,c)$ or $(|Z|,a)$. Then
\[
 H_{\rm lin}[f\psi]=\varepsilon\langle f^2\rangle+
             \tfrac12\langle|\nabla f|^2\rangle .
\]
Confinement gives $k\langle f^3\rangle\le B\langle f^3\rangle^{2/3}+1/2$. Removing the cap bounds the cube roots of the third moments by $y=B/c+.3$ and $z=B/a+.3$. In the charge we use Cauchy--Schwarz on the shifted momenta and $\Pi_3$, then H\"older on $b^2\langle|Y|^2|Z|\rangle$. Hence
\begin{equation}
 |q|/b\le\sqrt{2B(y^2+z^2)}+b y^2z<1186 .
 \label{eq:spin-ceiling}
\end{equation}
At $m=1186$ the trial energy must exceed $B$, else the lowest state at charge $mq$ violates Eq.~\eqref{eq:spin-ceiling}. Thus $\delta_{\rm col}>(B-E_{\rm G})/m^2>4\cdot10^{-7}$. Averaging $H_{\rm lin}$ with its complex conjugate in the original variables gives the same bound for $H_{N_{\rm c}}$.

\paragraph{A common bound for excited singlets.}
On singlets we need only treat $H_{N_{\rm c}}$. A real excited singlet changes sign by orthogonality to $\phi$. Close to $E$ its positive and negative parts would retain little overlap under imaginary-time evolution. We bound their overlap from below.

Write $H_{N_{\rm c}}=T+V$, $T=-\Delta_X/2$, and $\varepsilon=E+\delta_{\rm s}$ with $\delta_{\rm s}\le10^{-6}$. Normalize the two parts in magnitude to $f_\pm$, so $f_+f_-=0$. Testing the eigenvalue equation against either $f=f_\pm$ gives $T[f]+V[f]=\varepsilon$. Testing against that part times $w^2$, $w=\min(r,R_0)$, gives $c\langle w^3\rangle_f\le\varepsilon\langle w^2\rangle_f+1/2$. Thus $\langle r^2\rangle_f^{1/2}\le R_*=3,11/2,23/2$ for $N_{\rm c}=2,3,5$, respectively, since $c R_*>E_{\rm G}+10^{-6}+1/(2R_*^2)$.

For $K_s=\exp[-s(H_{N_{\rm c}}-E)]$ at $s=4/3$, Jensen's inequality gives $\langle f_\pm,K_s f_\pm\rangle\ge1-s\delta_{\rm s}$. Applying $\|K_s\|=1$ to $f_++f_-$ gives $\langle f_+,K_s f_-\rangle\le s\delta_{\rm s}$.

For a lower bound use the Feynman--Kac formula. The kernel of $K_s$ is the free heat kernel times the Brownian bridge average of $\exp[sE-\int_0^s V(X(\tau))\,d\tau]$. Draw the two endpoints $X^\pm$ independently with densities $f_\pm^2$. At fraction $u$ of time $s$ the free path is $A_u+W_u$, $A_u=tX^++uX^-$, $t=1-u$, with centered Brownian bridge $W_u$ of variance $\beta=stu$ per component. The overlap is the expectation of the kernel divided by $f_+(X^+)f_-(X^-)$ where the product is positive. Jensen's inequality gives
\begin{align*}
 \log(s\delta_{\rm s})&\ge\log\langle f_+,K_s f_-\rangle\\
 &\ge sE-\tfrac D2\log(2\pi s)-R_*^2/s
 -\tfrac12\sum_{\pm}\mathcal S(f_\pm)\\
 &\quad -s\int_0^1 \mathbb E\,V(A_u+W_u)\,du ,
\end{align*}
where $\mathcal S(f)=\int f^2\log f^2\,dX$. Color invariance gives $\mathbb E X^\pm=0$, hence the free action satisfies $\mathbb E|X^+-X^-|^2/(2s)\le R_*^2/s$.

Bound the entropy by the logarithmic Sobolev inequality $\mathcal S(f)\le2T[f]-D-\tfrac D2\log\pi$. To see this, set $d\mu=\pi^{-D/2}e^{-r^2}dX$, $\varrho\,d\mu=f^2dX$. Let $\varrho_t$ average $\varrho(e^{-t}X+\sqrt{1-e^{-2t}}X')$ over $d\mu(X')$. By parts the negative time derivative of $\int\varrho_t\log\varrho_t\,d\mu$ is $\tfrac12\int|\nabla\varrho_t|^2/\varrho_t\,d\mu$, bounded by $2e^{-2t}\int|\nabla\sqrt{\varrho}|^2d\mu$ by Cauchy--Schwarz. Integrate to equilibrium for smooth bounded densities bounded away from zero, then use truncation and smoothing of $\sqrt{\varrho}$ in Gaussian Sobolev norm and lower semicontinuity. On expansion second moments cancel, and $2\int f X\cdot\nabla f\,dX=-D$.

For the potential the adjoint Casimir gives $\sum_\alpha|\{U,t^\alpha\}|^2=|U|^2$, hence
\[
 \mathbb E_{W} V(A_u+W_u)=V(A_u)+\beta|A_u|^2+3d\beta^2/2 .
\]
In each bracket of $V(A_u)$ single-endpoint terms have zero mean by color invariance and are orthogonal in expectation to mixed terms. Each $X_i^\pm$ has covariance proportional to the color identity, so
$\mathbb E|\{X_i^+,X_j^-\}|^2=\mathbb E|X_i^+|^2\,\mathbb E|X_j^-|^2/d$.
Bounding the square of the two mixed terms together by twice the sum of squares gives
\[
 \mathbb E V(A_u)\le t^4 V[f_+]+u^4 V[f_-]+t^2u^2 R_*^4/d .
\]
Now $\mathbb E|A_u|^2\le(t^2+u^2)R_*^2$. Integrating in $u$ and using $T[f]+sV[f]/5\le\varepsilon$ gives
\begin{align*}
 \log\delta_{\rm s}\ge{}&
 D\left(1-\tfrac12\log(2s)\right)-(2-s)E_{\rm G}-2\times10^{-6}\\
 &-\frac{R_*^2}{s}-\frac{sR_*^4}{30d}
 -\frac{s^2R_*^2}{10}-\frac{ds^3}{20}-\log s .
\end{align*}
Using $\log(2s)<0.981$ and $\log s<0.288$, the right side exceeds $-8,-29,-140$ for $N_{\rm c}=2,3,5$, respectively. Together with the nonsinglet bound this proves the common gap.

\paragraph{Size of the fluctuations.}
To bound the shifts we use isotropy, which gives $S_5=\langle r^2\rangle_\phi/72$. Scaling the quartic Hamiltonian at $N_{\rm c}=5$ gives $\langle-\Delta_X\rangle_\phi=4E/3\le36$. The uncertainty product with $\langle r^2\rangle_\phi$ is $\ge72^2/4$, so $S_5\ge1/2$. The moment test above gives $\langle r^2\rangle_\phi^{1/2}<11.5$, hence $S_5<1.84$.

\subsection{Transfer to the lattice}\label{sec:spin-e}

At energies within $O(x)$ of the three-fermion threshold we expect the constant modes to remain in their singlet ground state. Gauss's law would then require the three fermions to form a singlet themselves. To count these states and resolve their $O(x^{4/3})$ splittings we bound the energy error of the projection and track the rotation phases.

\paragraph{Projection onto the matrix ground state.}
Let $P_s$ project onto $\phi$ in $C$ coordinates, with energy $E_s=\lambda_5 E$. By Eq.~\eqref{eq:compact-tune} each $\lambda_{N_{\rm c}}>\sigma/2$, $\sigma=x^{2/3}$, giving the common gap bound
\begin{equation}
 \Delta_{\rm slow}=\tfrac12 e^{-140}\sigma.
 \label{eq:spin-gap}
\end{equation}
Thus $\Delta_{\rm slow}^{-1}<10^{63}/\sigma$. Since $\phi$ is a singlet, Gauss's law requires the fast part of $P_s\xi$ to be one too. Projecting $M_2$ gives the common vacuum shift $q_*=\langle\phi,Q_{\rm f}\phi\rangle$ plus a diagonal $\widehat\Delta$, zero in vacuum and on triples given by
\begin{equation}
 \Delta_{\mathcal T}
 =\frac{g^{4/3} S_5}{5^{1/3}h}\sum_{j=1}^{3}C_2(R_j).
 \label{eq:spin-shifts}
\end{equation}
Indeed $\langle X_i^\alpha X_j^\beta\rangle_\phi=S_5\delta_{ij}\delta^{\alpha\beta}$. The two transverse Pauli matrices flip spin with unit amplitude, canceling the two in $2h$. Summing colors gives the Casimir and rescaling supplies $\lambda_5^2/5=g^{4/3}/5^{1/3}$.

\paragraph{Errors in the projection.}
Projection can enlarge the support. Before splitting $\xi=u+v$, $u=P_s\xi$, we therefore set $M_2$ and the error densities to zero for $t>2\mu$, with $\mu=2\cdot10^{-79}$ in vacuum and $46\cdot10^{-84}$ at $3p$. This leaves the forms on $\xi$ unchanged. No derivative acts on the cutoff.

For bounded Lipschitz $w$ the ground equation gives
\[
 K_C[w\phi]=E_s\|w\phi\|^2
           +\tfrac12 g^2\|(\nabla_C w)\phi\|^2 .
\]
In the variables of Eq.~\eqref{eq:spin-scale}, take $w$ to be $(1+r)^{j-1/2}$ capped at a large constant. Since $H_{N_{\rm c}}\ge r$, the left side in matrix units controls $\langle r w^2\rangle_\phi$. With $|\nabla_X w|\le j w$, H\"older's inequality gives, on removing the cap,
$\|(1+r)^j\phi\|\le[2(E+j^2+1)]^j$ for $1\le j\le100$.

For one simple group or the product in Sec.~\ref{sec:sm}, the second and fourth moments of $|A|/\sigma$ are $\le8\cdot404^2,10^{16}$, respectively, since $\lambda_{N_{\rm c}}/\sqrt{N_{\rm c}}\le2\sigma$ and $E\le200$ per factor. Through degree eight, even weighted by the positive matrix energy density divided by $\sigma$, moments are $<10^{40}$ by the same identity, product rule and $(1+r_1+r_2)^j\le2^j\sum_i(1+r_i)^j$. Degree 200 bounds the cutoff error in $P_s M_2P_s$ by $x^4$. Tapering $\phi$ linearly from $t=x^{.55}/2$ to $x^{.55}$ costs $<x^{12}$ in squared norm and energy since $r\ge x^{-7/60}/4$ there.

Let $R'$ denote $R_{\rm err}$ without $x^{1.3443}$. On $u$, the moments above, $E_s\le100\sigma$ and $B(t)\le10^{262}t^4$ give
\begin{align*}
 \|M_2u\|^2&\le10^{58}\sigma^4,\\
 R'[u]&\le10^{72}\sigma^3+10^{278}\sigma^4+100 x^{.687}\sigma .
\end{align*}
On $v$ we use $B(t)\le10^{-7}t^2$, $H_s\ge.1t$, $K_C\le10001H_s$ and $M_2\ge-mt^2$, with $m=10^{13}$ in vacuum and $10^{15}$ for triples. Thus $-M_2[v]+2R'[v]\le5\cdot10^{-65}H_s[v]$.
The scalar and kinetic fractions are at most $20\mu(m+2\cdot10^{-7}+4\cdot10^{30}\mu)$ and $20002(4\cdot10^{12}\mu^2+x^{.687})$, respectively. We use a quarter of the gap to control mixing,
\begin{align*}
 R'[\xi]&\le2R'[u]+2R'[v],\\
 2|\langle v,M_2u\rangle|&\le
 \tfrac14\Delta_{\rm slow}\|v\|^2+
 4\|M_2u\|^2/\Delta_{\rm slow}.
\end{align*}
The last term is below $10^{123}\sigma^3$.

To bound link fluctuations below we will need the energy carried by $v$ as well as its norm. We therefore reserve $e^{-280}H_s[v]$. Since $|q_*|\le10^{28}\sigma^2$, $(5\times10^{-65}+e^{-280})(E_s+\Delta_{\rm slow})+|q_*|<\Delta_{\rm slow}/4$. On the rest use $H_s[v]\ge(E_s+\Delta_{\rm slow})\|v\|^2$. Errors independent of $v$, including localization and tapers, are at most $3x^{1.3443-4/3}+10^4 x^{.687-2/3}+10^{-6}<.00015$ in units of $\sigma^2$. Since $1-\|u\|^2=\|\psi_e\|^2+\|\eta\|^2+\|v\|^2$, Eq.~\eqref{eq:spin-interior} gives
\begin{align}
 &(\mathcal H-e_*-E_s-q_*)[\psi]\nonumber\\
 &\quad\ge\widehat\Delta[u]+\tfrac12\Delta_{\rm slow}(1-\|u\|^2)
             +\mathcal B-.00015\sigma^2,\label{eq:spin-compress}\\
 &\mathcal B=\tfrac12(d_e\|\psi_e\|^2+10^{-3}\|\eta\|^2)
                       +e^{-280}H_s[v].\nonumber
\end{align}
Conversely we taper $\phi$, attach $J(C)$ and cut off the Gaussian as in Sec.~\ref{sec:spin-c}. After normalization the energy above $e_*+E_s+q_*$ is at most the expectation of $\widehat\Delta$ plus $.00015\sigma^2$.

\paragraph{Counting states with their symmetry labels.}
To transfer the rotation phase, let $\mathcal R_0$ be the action of $\mathcal R_{\hat p}$ on the retained states at zero field. Radial transport, the positive Gaussian and the Weyl basis maps respect simultaneous rotations of the background and fast states. Thus $\mathcal R_{\hat p}J(C)=J(\mathcal R_{\hat p}C)\mathcal R_0$. The cutoffs and $\phi$ are invariant, so lifting and projection preserve the rotation eigenvalue as well as the labels of Sec.~\ref{sec:band-a}. Dividing the rotation phase of a lifted triple by that of the lifted vacuum thus leaves exactly the product of the three spin phases.

For unrestricted momentum the projected space has dimension one. Every two-dimensional space contains a unit vector with $u=0$. Thus min--max gives a unique vacuum with filled-sea labels and gap $\ge\Delta_{\rm slow}/2-.0003\sigma^2>.1x$.

At $3p$ lifting the 54 singlets preserves linear independence since $J$ is isometric and the tapers common. By Eq.~\eqref{eq:spin-shifts} and $S_5<1.84$, the energy expectation of every normalized superposition is below $3h+x/2$ after vacuum subtraction. By min--max at least 54 levels lie below this bound. Any 55-dimensional space contains a unit vector with $u=0$, costing at least $3h+\Delta_{\rm slow}/2-.0003\sigma^2>3h+20x$. Applying both bounds in each symmetry sector proves the exact multiplicities in both windows. Any rotation eigenstate in either window has $u\ne0$ by Eq.~\eqref{eq:spin-compress}, so its projection fixes its rotation phase. In particular the unique state selected in Eq.~\eqref{eq:spin-phase} has phase $e^{i\pi/3}$ relative to the vacuum.

For the $j$th level in a sector lift the first $j$ eigenvectors of $\widehat\Delta$. Conversely, among the first $j$ physical states choose a unit combination with $u$ orthogonal to the first $j-1$ model vectors. Since $\Delta_{\rm slow}/2$ exceeds every shift, Eq.~\eqref{eq:spin-compress} gives at least the $j$th model energy minus $.00015\sigma^2$. Subtracting the vacuum cancels $E_s+q_*$ with error $\le.0003\sigma^2$, proving Eq.~\eqref{eq:spin-energy}.

\paragraph{Ratio of the energy shifts.}
For any two levels of the indicated types the coupling and variance cancel at leading order. The Casimir sums give $(48/5)/(42/5)=8/7$, yielding
\begin{equation}
 \left|\frac{D_{TTf}}{D_{FFT}}-\frac87\right|\le .0037.
 \label{eq:spin-ratio}
\end{equation}

Indeed $S_5\ge1/2$ and $g/x>1/2$ by Sec.~\ref{sec:spin-matrix-gap} and Eq.~\eqref{eq:compact-tune}. Equation~\eqref{eq:spin-energy} then gives $D_{FFT}>.178\sigma^2$ and $|D_{TTf}-(8/7)D_{FFT}|\le(1+8/7)\cdot.0003\sigma^2$.

\paragraph{Link fluctuations in the physical vacuum.}
The current measurement in Sec.~\ref{sec:gs-physical} uses parallel transport. To control its effect we bound the fluctuations of closed link products in the physical vacuum. Equation~\eqref{eq:spin-compress} and the trial bound give $\mathcal B+\tfrac12\Delta_{\rm slow}(1-\|u\|^2)\le.0003\sigma^2$, hence $\|\eta\|<\sigma$. For any invariant $|f(C)|\le1$, Cauchy--Schwarz applied to $\xi=u+v$ gives $|\langle\chi\psi,f\chi\psi\rangle-\langle f\rangle_\phi|\le4\sqrt{1-\|u\|^2}<x^{.04}$.

Before projection the interior costs at least the ground energy $E_g=\inf\operatorname{spec}\mathcal H$ per unit squared norm and the exterior pieces together cost at least $d_e\|\psi_e\|^2$. Thus $(d_e-E_g)\|\psi_e\|^2\le10^{237}x^2$. The trial gives $E_g<10^{-82}$, hence $\|\psi_e\|\le10^{159}x$. Together the discarded norms are below $x^{.59}$.

The moment on $u$ gives $\|t\xi\|\le10^3\sqrt x$ using $t^2\le t$ inside the chart, $.1t\le H_s$ and $H_s[v]\le.0003e^{280}\sigma^2<x/10$. The Gaussian covariance bounds the transverse root mean square radius by $n^2$. Telescoping link products bounds their distance from identity by $10^5(t+nx|z|)$ simultaneously on all paths of length $\le100n$. Using unitarity on discarded components gives for closed paths in the physical vacuum
\[
 \left\langle\max_{|\Gamma|\le100n}\|U_\Gamma-1\|_{\rm F}^2
 \right\rangle^{1/2}\le10^{10}\sqrt{x}.
\]

\SupplementSection{Interacting doubling arguments and the sign of screening}{sec:gs}

We have seen how handedness appears in the physical spectrum. To see how the construction evades the interacting doubling argument, we first study the matter theory alone. The argument uses the inverse retarded fermion propagator at zero frequency as a one-particle Hamiltonian~\cite{Sh93,Sh93Long,GS,GS2}. At identity links in infinite volume this Hamiltonian must be singular for every finite set of local fields resolving the Weyl poles at fixed $\mathrm{SU}(5)$ weight.\footnote{For the related locality question in bosonization and exact lattice representations in one spatial dimension see Refs.~\cite{BosonNN,ExactMap}. For chiral symmetries in rotor and Villain models see Refs.~\cite{DiracRotor,VillainFerm,Copetti} in one spatial dimension and Refs.~\cite{BosonicAxial,BosonicChiral} in three.} To test whether the singularity affects screening we compute the response of the full matter current, first to an external field and then with dynamical links.

\subsection{Propagator zeros and the choice of fields}\label{sec:gs-choice}

To admit charged states we set the links in Eq.~\eqref{eq:mat-assembled} to unity and omit the gauge Hilbert space and Gauss projection. This \emph{reduced model} has global $\mathrm{SU}(5)$ symmetry. We take infinite volume at fixed lattice spacing and matter coefficients. The rotors add only finite-dimensional, even local operators. They commute with disjoint fields, so the iteration giving the fermionic Lieb--Robinson bound~\cite{NSYF} goes through unchanged in form. We use this bound in the smoothness argument of Ref.~\cite{GS}. We restore dynamical links in Sec.~\ref{sec:gs-physical}.

\paragraph{Zeros at the doubler momenta.}
Removing a doubler pole can leave a zero of the propagator. Consider the zero-frequency retarded propagator $\mathcal R_{\mathrm L}(k)$ of one $\mathrm L$ spinor at lattice momentum $k$. We use $+i$ times the anticommutator at positive times [Eq.~\eqref{eq:gs-measure}]. Particle--hole exchange $\Theta$ and time reversal $\mathcal T_{\rm rev}$ (Sec.~\ref{sec:matter-a}) give, respectively,
\[
 \mathcal R_{\mathrm L}(-k)=-\mathcal R_{\mathrm L}(k)
 =\sigma_2\mathcal R_{\mathrm L}(k)^*\sigma_2 ,
\]
where $*$ denotes entrywise conjugation. At each of the seven nonzero corners with components $0$ or $\pi$, $-k$ coincides with $k$ modulo $2\pi$. The propagator is regular there (Sec.~\ref{sec:gs-pole}), so it vanishes.

Adding $\mathrm R$ removes all seven zeros. At these corners the kinetic term vanishes, so $i\partial_t\mathrm L=d(k)\mathrm R$ in lattice units, with $d(k)>0$ [Eq.~\eqref{eq:mat-hop}]. In the retarded correlator with $\mathrm L^\dagger$ at zero frequency we integrate $-\partial_t\langle\{\mathrm L(t),\mathrm L^\dagger(0)\}\rangle$ with a convergence factor. Only the equal-time anticommutator survives since the spectrum at this momentum is gapped. Thus $\mathcal R_{\mathrm{RL}}=\mathcal R_{\mathrm{LR}}=I/d(k)$, making the enlarged matrix invertible even with $\mathcal R_{\mathrm{LL}}=0$.

At the Weyl crossing, the two eigenvalues associated with $\mathrm R$ tend to zero while the two associated with $\mathrm L$ diverge, for each generation and gauge weight. Only the $\mathrm{LL}$ block has a pole [Sec.~\ref{sec:gs-pole}]. The regular $\mathrm{RR}$ block is odd in $k$ at zero frequency since the extra sign under $\Theta$ occurs twice. The mixed blocks stay bounded, so eliminating the divergent $\mathrm{LL}$ block leaves a matrix tending to zero.

\paragraph{The test for an arbitrary choice of fields.}
We use Berry flux to test whether further fields can remove every zero~\cite{GS,GS2}. For a smooth periodic Hermitian Hamiltonian with finitely many bands, the Berry flux of the occupied bands through a small sphere around a Weyl crossing, in units of $2\pi$, is their first Chern number. Each Weyl fermion contributes one unit with sign fixed by handedness. If these are the only Fermi points, Stokes' theorem on the punctured momentum torus forces zero total flux in each symmetry sector~\cite{WittenBerry}. This is the doubling constraint~\cite{NN1,NN,Friedan} (see also the anomaly argument in Ref.~\cite{KS81}).

Fix one $\mathrm{SU}(5)$ weight in $\mathbf{10}$ or $\overline{\mathbf5}$. Write $G(iu,k)$ for the infinite-volume matrix of retarded propagators at imaginary frequency $iu$, $u>0$ [Eq.~\eqref{eq:gs-measure}]. Away from the crossing we take $u\downarrow0$ at fixed $k\ne0$ to obtain the static propagator $\mathcal R(k)$. At $k=0$ we instead extract the residue along the imaginary frequency axis. The fields resolve the Weyl poles if $\lim_{u\downarrow0}(-iu)G(iu,0)$ has rank six, two spin amplitudes per generation. One spinor can overlap all three generations but resolves at most two amplitudes.

For this test we allow all local fields of odd fermion parity with this weight, including composites. For any finite set resolving all six amplitudes a propagator eigenvalue must vanish away from the crossing or tend to zero at it. This requires Weyl poles only in the infrared scaling limit, without assuming stable particles at nonzero momentum.

\subsection{Infrared comparison at fixed matter coefficients}\label{sec:gs-soft}

To separate the Weyl pole from the multiparticle continuum we need both energies and matrix elements. Section~\ref{sec:matter-f} made the light modes free near zero momentum. Restoring the physical hopping in one step would cost a norm error growing with volume. Instead we halve the radius of the free region at each step. The gap of the joined system is bounded below by a constant times this radius, but the change in the hopping falls much faster. This gives a bound on the \emph{relative} error in excitation energies, uniform in volume [Eq.~\eqref{eq:gs-relative}]. The same change of basis that compares the spectra changes each local interpolating field by a vanishing amount as the free region shrinks. We can therefore compare pole residues as well as excitation energies.

In lattice units let $H_0$ be the reduced Hamiltonian on an even torus of side $n>2M$ with antiperiodic fermions. For $\lambda=1,1/2,1/4,\ldots$ define $H_\lambda$ by interpolating the $\mathrm L$ kinetic term to $-\boldsymbol\sigma\cdot k$ and the mixing with $\mathrm R$ to zero with weight $\chi_{3/64,1/16}(k/\lambda)$ (Sec.~\ref{sec:matter-b}). Thus the protected modes $|k|\le 3\lambda/64$ are free. We subtract each vacuum energy.

\paragraph{A gap at each momentum scale.}
To keep a gap proportional to $\lambda$ while restoring the hopping, we temporarily couple the system to its reflected copy (Sec.~\ref{sec:matter-f}) by a Dirac mass acting only on free modes,
\[
 \mu_\lambda(k)=\frac{\lambda}{512}
     \chi_{1/128,3/256}(k/\lambda).
\]
For the resulting Hamiltonian $H_{\rm join}$ of minimum energy $E$ we construct a unitary $U_{\rm prep}$ taking the product $o$ of Sec.~\ref{sec:matter-f} to the vacuum, with
\[
 A=U_{\rm prep}^\dagger(H_{\rm join}-E)U_{\rm prep}
 \ \ge\ b_\lambda\lambda N_{\rm def}.
\]
Here $N_{\rm def}$ counts sites differing from $o$, so $b_\lambda\lambda$ bounds the cost per defect from below. At scale one Sec.~\ref{sec:matter-f} gives $A\ge10^{-485}N_{\rm def}$, allowing $b_1=4a_{\rm IR}$ with $a_{\rm IR}=10^{-900}\delta/8$.

First we interpolate linearly from $\mu_\lambda$ to $\mu_{\lambda/2}$ at fixed protection. Only free modes of energies $\pm\sqrt{|k|^2+\mu^2}$ at instantaneous mass $\mu$ change. We transport their negative-energy projector $P$ with generator $[\dot P,P]$, dots denoting interpolation derivatives. Both cutoff functions equal one through $|k|=\lambda/256$. Outside, $|k|$ exceeds the initial mass, so even removing it entirely retains at least $1/\sqrt2$ of the initial energy. Each excitation thus retains at least half its cost, giving $A\ge b_\lambda(\lambda/2)N_{\rm def}$.

At fixed new mass we interpolate the protection cutoff linearly from scale $\lambda$ to $\lambda/2$ with $s\in[0,1]$. While the gap exceeds $\nu=a_{\rm IR}\lambda/4$, the filtered generator $F_s$ of Sec.~\ref{sec:matter-f} at threshold $\nu$ transports the interacting vacuum. With $\dot U_{\rm prep}=F_s U_{\rm prep}$,
\[
 \begin{aligned}
 \dot A&=U_{\rm prep}^\dagger Y_s U_{\rm prep}-\dot E,\\
 Y_s&=\dot H_{\rm join}+[H_{\rm join},F_s].
 \end{aligned}
\]
The filter removes all matrix elements of $Y_s$ between the vacuum and excited states, so $\dot A o=0$. We will bound the energy change per defect by
\begin{equation}
 -\frac{a_{\rm IR}\lambda^{12}}{100} N_{\rm def}\le\dot A
 \le\frac{a_{\rm IR}\lambda^{12}}{100} N_{\rm def} .
 \label{eq:gs-form}
\end{equation}
Integration then allows $b_{\lambda/2}=b_\lambda-a_{\rm IR}\lambda^{11}/50$. The decreases sum to less than $a_{\rm IR}/20$, so $A\ge (a_{\rm IR}\lambda/2)N_{\rm def}$ throughout. Every state orthogonal to $o$ has at least one defect, preventing the gap from reaching $\nu$.

\paragraph{The small change in the hopping.}
High-order matching suppresses $\dot H_{\rm join}$ throughout its support $|k|\le\lambda/16$. For $u(t)=F_{\rm kin}(t)-t$ or $d_1(t)$, $u$ vanishes through order $R$ at zero. The polynomials $F_{\rm kin}'-1,d_1$ in $z=\cos t$ have degree at most $M$ and magnitude at most $e^{-1.13M}$ on $[\cos(0.101),1]$ (Sec.~\ref{sec:matter-b}). Markov's inequality contributes at most $500M^2$ per $z$ derivative and the chain rule at most $R^R$ terms through order $R$, a total factor below $(100M)^{10R}$. This leaves a bound $e^{-M}$ since $10R\log(100M)<0.13M$ by Eq.~\eqref{eq:scales-hop}. For $0\le j\le R$ and $|t|\le\lambda/16$, Taylor's formula gives $|u^{(j)}(t)|\le \eta_\lambda\lambda^{-j}$ with $\eta_\lambda=e^{-R}\lambda^R$. Each derivative of the rescaled cutoff likewise brings a factor $\lambda^{-1}$.

\paragraph{Locality of the vacuum rotation.}
As the gap shrinks the filter acts over longer distances. We must show that the small hopping correction still controls the rotation. We measure the spatial decay of an interaction $B$ by writing it as a sum of terms $B_{y,r}(t)$ supported on maximum-norm balls of radius $r$ about $y$ as in Sec.~\ref{sec:matter-f}. Set $J_j(B)=\sup_{y,r,t}(1+r)^j\|B_{y,r}(t)\|$. For the varying hopping $J_j$ is at most $2^{j+60}$ times the largest entry or pure derivative through order $j+8$. Integrating by parts $j+8$ times along a maximal displacement $r\ge1$ gives $r^{-j-8}$ for each of $24r^2+2$ displacements and fewer than $10^{14}$ varying entries including adjoints. At $r=0$ use the symbol itself. We periodize afterward with antiperiodic signs.

Put $p=100(j+10)$ and $C_j=2^{p^3}$. For evolution $V$ over time $T$ generated by $G$ we claim $J_j(V^\dagger B V) \le C_j(1+T)^p(1+J_p(G))^p J_p(B).$ We retain a range growing slowly with $r$, so that the discarded terms are small and propagation to the boundary still requires many steps. To see this, set $J_p(B)=1$ and decompose the evolved terms by differencing successive restrictions to balls about each center. At radius $r$ retain input through radius $r/4$ and generator terms of radius at most $r_{\rm g}=\lfloor r^{1/4}\rfloor$ contained in the ball. The error from omitted input is at most $4^{p+1}(1+r)^{1-p}$. With $g=J_p(G)$ the omitted long generator terms cost at most $10^6 Tg(1+r)^3(1+r_{\rm g})^{4-p}$ by Duhamel's formula summed over sites of the ball.

At $r\ge32$ the omitted short terms are at least $r/2$ from the retained input. A chain of overlapping terms advances at most $2r_{\rm g}$ per step and thus needs at least $r/(4r_{\rm g})$ steps. The sum of generator norms through any site, weighted by support volume, is at most $2\cdot27^2g$. Weighting each step in the commutator expansion by $e^2$ bounds the series by $\exp(4e^2\,27^2 Tg-r/(2r_{\rm g}))\le e^{-r^{3/4}/4}$ for $r^{1/4}\ge10^6 Tg$. Endpoint sums cost at most $10^6(1+r)^6 Tg$. For $r<32$ or $r^{1/4}<10^6 Tg$ we use the norm bound four. Add the errors at successive radii and multiply by $(2+r)^j$ to obtain the claim.

In $F_s,Y_s$ integration replaces $(1+T)^p$ by at most $C_j\nu^{-p-1}$. Section~\ref{sec:matter-f} bounds the kernels by $10^4e^{-0.1\sqrt{\nu |t|}}$ in absolute value. Integrating against $(1+|t|)^p$ with $z=\sqrt{\nu |t|}$ gives at most $4\cdot10^4\,2^p[100+10^{2p+2}(2p+1)!]\nu^{-p-1}$.

\paragraph{Energy change per defect.}
To bound the energy cost locally we use $\dot A o=0$ as in Sec.~\ref{sec:matter-f}. Subtract the mean in $o$ from each term of $U_{\rm prep}^\dagger Y_s U_{\rm prep}$. Split each vector created from $o$ by defect pattern, assigning equal shares to its defective sites. For a share assigned to site $z$, use the ball centered at $z$ just large enough to contain the entire defect pattern. Group by $z$ and this radius. Since $\dot A o=0$ the shares sum to zero at each site and distance. We can thus subtract each vector times the vacuum bra on that ball plus its adjoint without changing the sum. Each modified term now kills its local vacuum and is bounded in absolute form by its norm times the local defect count. A radius-$r$ term gives at most $54(1+r)^4$ assignments within $3r$ of its center, each of norm at most twice the original norm. Counting at most $(6r+1)^3$ centers per defect gives $|\langle\dot A\rangle| \le 10^{10}J_{3000}(U_{\rm prep}^\dagger Y_s U_{\rm prep})\langle N_{\rm def}\rangle.$

To avoid losing derivatives at every scale we treat the full preparation as one evolution. We apply the locality bound twice, first to conjugation by $U_{\rm prep}$ and then, inside the filter, to evolution by $H_{\rm join}$. The bound on $J_{3000}$ thus requires order $p_2=301000$ on $Y_s$ and the preparation generator, hence $p_3=30101000$ on the filter inputs.

We collect the powers of $B_\lambda=2/\lambda$. Through order $p_3$ the input moments are at most $B_\lambda^{10^{15}}$, with the extra factor $\eta_\lambda$ for $\dot H_{\rm join}$. The initial preparation and interaction obey the bounds of Sec.~\ref{sec:matter-f} with strength and length enlarged to $10^{10^6}$ and exponent reduced to $1/8$. Put $d=p_3+8$. Maximizing $z^{8d}e^{-z}$ contributes at most $4\cdot10^6(d+3)+28(8d+8)$ in the base-two logarithm including length and strength. For the cutoffs and free rotation use the sum of absolute Taylor coefficients through $d$ at radius $2^{-2000}/(d+1)$ in one rescaled momentum component. Each step argument varies by less than $2^{-1900}/(d+1)$ in this norm. For step exponentials the order-$i$ bound $(10d)^i$ ($i\ge1$, Sec.~\ref{sec:matter-b}) and denominator bound $0.1$ control reciprocals by geometric series. The squared free mode energy divided by $\lambda^2$ is at least $1/1024^2$ on the rotation, so its inverse square root has norm below $2048$ by binomial expansion. Forming $P,[\dot P,P]$, restoring derivatives and applying the Fourier bound adds at most $100+d(2000+54+100)$ in base $B_\lambda$, including $d!(d+1)^d$, product rules and $\lambda^{-d}$. The total exponent is below $10^{15}$.

For $p=p_2,p_3$ an evolution adds at most the exponent $\mathcal E(p)=3p^3+2\cdot10^{15}+p(10^{15}+1)+10^6(p+1).$ This covers two factors of $C_j$, the input moments, $(1+J_p(G))^p$, and either $\nu^{-p-1}$ with $\nu>10^{-2400}\lambda$ or the preparation duration, at most $10/\lambda$. Linearity in $\dot H_{\rm join}$ preserves $\eta_\lambda$. In particular $J_{p_2}(F_s)$ and $J_{p_2}(Y_s)$ are bounded by $\eta_\lambda B_\lambda^{\mathcal E(p_3)}<1$ at each scale. The initial and free generator bounds therefore suffice. With $\mathcal E(p_3)+\mathcal E(p_2)+3000^3+10^{10}<1.13\cdot10^{23}$ and $R=10^{24}$ we obtain
\[
 \begin{aligned}
 10^{10}J_{3000}(U_{\rm prep}^\dagger Y_s U_{\rm prep})
 &\le \eta_\lambda B_\lambda^{1.13\cdot10^{23}}\\
 &<10^{-2400}\lambda^{100}\\
 &\le a_{\rm IR}\lambda^{12}/100.
 \end{aligned}
\]
This proves Eq.~\eqref{eq:gs-form} uniformly in volume and also gives $J_{3000}(F_s)=O(\lambda^{100})$.

\paragraph{Returning to one copy.}
The free modes $|k|\le\lambda/64$ contain the full support of the new mass throughout the cutoff change. The other modes factor by copy, each with a unique vacuum and gap at least $c_{\rm IR}\lambda$, $c_{\rm IR}=a_{\rm IR}/2$. The variation of the hopping vanishes for $|k|\le3\lambda/128$. Thus $\dot H_{\rm join}$ acts only on the independent factors, and its filter splits by copy. Filter one copy's varying hopping under the joined evolution and take the normalized partial trace over the other. This preserves the sum and support and contracts norms, giving the same $J_{3000}$ bound without sharply cutting off momenta in local terms.

The integrated change in Eq.~\eqref{eq:gs-form} is at most $\lambda^{11}/50$ relative to $(a_{\rm IR}\lambda/2)N_{\rm def}$. Test the form on one complementary factor with the others in their vacua. Removing the mass restores identical nonnegative free energies on both sides, with a unique filled sea by antiperiodicity.

At fixed $n$ the cutoff eventually falls below the smallest allowed momentum and the protected Hamiltonian coincides with $H_0$. Composing the single-copy transports from scale $\lambda$ to that point gives a unitary $D_\lambda$ with
\begin{equation}
 (1-\epsilon_\lambda)H_\lambda
 \le D_\lambda^\dagger H_0D_\lambda
 \le (1+\epsilon_\lambda)H_\lambda,\qquad
 \epsilon_\lambda=\lambda^{10}/10 .
 \label{eq:gs-relative}
\end{equation}
This follows by multiplying the relative factors using $\sum_{j\ge0}2^{-10j}<2$. The comparison preserves translations, fermion parity and color.

This excludes zero-energy excitations at nonzero momentum. At scale one free excitations cost at least the distance of their total momentum from the nearest reciprocal lattice vector by the triangle inequality. The complement is gapped and the momentum torus compact. Thus every excitation of $H_0$ has $E\ge c|k|$ for some $c>0$, with momentum $k$ relative to the vacuum in the centered cell.

\paragraph{Spectral comparison.}
To resolve energies of order $s\to0$, fix $B_0>0$ and take dyadic $\lambda$ proportional to $s$ with $3B_0s<\min(c_{\rm IR},1/64)\lambda$. Only free Weyl excitations of $H_\lambda$ occur through $B_0s$. Order the spectra of $H_0$ and $H_\lambda$ with multiplicity. By the variational principle the relative difference of corresponding positive excitation energies is $O(s^{10})$ whenever either lies below $B_0s$. For matrix elements we use smooth $f$ supported in $[-B_0,B_0]$. Then
\[
 \|D_\lambda^\dagger f(H_0/s)D_\lambda
            - f(H_\lambda/s)\|=O_f(s^{10}).
\]
Inversion reverses the form inequalities for $1+H/s$, so the bounded resolvents $(1+H/s)^{-1}$ differ by $O(\epsilon_\lambda)$ in this basis. Apply Fourier inversion and Duhamel's formula to $f(H/s)$ as a smooth function of this resolvent. Three bounded derivatives suffice to control the first absolute Fourier moment uniformly at fixed compact support.

\paragraph{Transport of local fields.}
To compare pole residues we also need $D_\lambda$ on Fourier modes. For an odd operator $\mathcal O$ of radius $r$, a sum of translates with coefficients of unit $\ell^2$ norm has norm at most $C(1+r)^{3/2}\|\mathcal O\|$. Its anticommutator with its adjoint involves only $O((1+r)^3)$ overlapping translates per site.

At each scale $\lambda'\le\lambda$ only generator terms meeting the input contribute to the commutator. For radius $d$ there are at most $27(1+r+d)^3$ centers, with output radius at most $r+2d$. By translation invariance the same bound for sums of translates applies to each commutator, giving $C'(1+r)^{9/2}J_{3000}(F_s)\|\mathcal O\|$ after summing over $d$. Integrating and telescoping the unitary conjugations gives a change of $O(\lambda^{100})$ under $D_\lambda$, uniformly in volume.

\paragraph{Infinite volume.}
To reach $k=0$, absent on the antiperiodic grids, we take infinite volume. At scale one the joined preparation and inverse converge on local observables by Sec.~\ref{sec:matter-f}. To remove the join we rotate its occupied and empty subspaces to those of the uncoupled copies. The rotation and inverse are bounded and smooth away from zero. Their action on site orbitals converges in $\ell^2$ by Riemann summation and Parseval's identity, hence in norm on local fields by the canonical anticommutation relations.

As $n$ grows, $D_1$ can involve arbitrarily many rotations. To fit them into a finite time, assign the step at $\lambda'$ duration $\lambda'$ and divide its generator by $\lambda'$. The total time is at most two and the rescaled $J_{3000}$ is $O((\lambda')^{99})$. The locality estimate at $j=20$ thus holds uniformly for the entire evolution and inverse. On a fixed ball the integrated norm of the omitted small-scale steps tends to zero. At retained scales truncate filter times and radii using the uniform tails. Local coefficients then converge by Riemann summation. Removing restrictions gives mutually inverse norm limits on local observables.

The full transformation takes the product state to a pure clustering state. It commutes with translations by two sites so local approximations to the transformed observables hold uniformly as their supports separate. The unjoined copies factorize, so each has a pure, translation- and color-invariant vacuum. Smooth spectral tests on local vectors pass to this limit by Fourier integration and finite-time locality.

Write $\Omega_\lambda$ for the limiting vacuum of $H_\lambda$, including $\lambda=0$. The limiting change of basis
\[
 V_\lambda\mathcal O\Omega_0=
 \left(\lim_{n\to\infty}D_\lambda^\dagger\mathcal O D_\lambda\right)\Omega_\lambda
\]
is unitary between the vacuum representations. Indeed $D_\lambda$ maps the vacuum rays, preserving inner products on local vectors, and the inverse converges as well. The smooth spectral comparison passes to matrix elements on this dense set with the same uniform bound, hence holds in operator norm.

The protected momentum projection converges on site orbitals in $\ell^2$ as above. Products of soft and complementary fields span a dense set on $\Omega_\lambda$. The gap $c_{\rm IR}\lambda$ keeps excitations of the complementary modes above $2B_0s$. Let $P_{\rm W,\lambda}$ project onto the free Weyl Fock space tensored with the complementary vacuum. Using a smooth cutoff equal to one through $B_0s$ and zero above $2B_0s$ gives
\[
 \|(1-P_{\rm W,\lambda}) V_\lambda
 {\bf1}_{[0,B_0s]}(H_0)\|=O_{B_0}(s^{10}).
\]
Thus the Weyl excitations exhaust the reduced scaling limit for both fermion parities. In particular there is no independent massless bosonic branch at this resolution.

\subsection{The singular part for arbitrary local fields}\label{sec:gs-pole}

Even at fixed momentum a composite field can create a continuum of states. To use Berry flux we must isolate the Weyl pole and bound the singularity of the continuum at the crossing.

Let $\mathcal O_i(y)$ be translates of local fields of odd parity carrying the chosen weight. The conjugate weight lies in a different sector. Set $\widetilde{\mathcal O}_i(k)=n^{-3/2}\sum_y e^{ik\cdot y}\mathcal O_i(y)$. In the vacuum $\Omega$ of $H_0$ combine addition and removal in $\widetilde{\mathcal O}_i(k)\Omega\ \oplus\ \overline{\widetilde{\mathcal O}_i(k)^\dagger\Omega}$, bars denoting conjugation. Between these vectors the spectral projections of $H_0\oplus(-\overline H_0)$ define a positive matrix measure $d\mu_k(E)$ with negative energies for removal. In the convention of Ref.~\cite{GS},
\begin{equation}
 G(iu,k)=\int\frac{d\mu_k(E)}{E-iu},\qquad
 \mathcal R(k)=\lim_{u\downarrow0}G(iu,k)\quad (k\ne0).
 \label{eq:gs-measure}
\end{equation}
Positive and negative $u$ give the retarded and advanced branches, with $G(-iu,k)=G(iu,k)^\dagger$. In the static limit, where it exists, the opposite signs of $E$ allow cancellation even in a gapped channel with positive spectral weight.

The time transform of $d\mu_k$ is the spatial Fourier sum of the vacuum anticommutator. Rapid decay outside a cone~\cite{LR,NSYF} gives convergence along any sequence of allowed momenta $k_n\to k$, including $k=0$. The translate estimate for $[H_0,\mathcal O_i(y)]$ bounds the second moment uniformly, giving tightness. The limiting transform thus determines the weak limit by polarization. Each momentum derivative inserts a distance, giving a bound $C_j(1+|t|)^{3+j}$ at order $j$. At $k\ne0$ we have $|E|\ge c|k|$ (Sec.~\ref{sec:gs-soft}). Smoothly cutting off the resolvent inside this gap gives smoothness away from $(u,k)=(0,0)$.

To identify the pole let $\mathrm L_\alpha(k)$ annihilate the corresponding elementary mode, with $\alpha$ indexing the six spin and generation amplitudes. The overlaps $Z_{\alpha i}(k)=\langle\{\mathrm L_\alpha(k),\widetilde{\mathcal O}_i(k)\}\rangle$ are smooth since the equal-time anticommutators have finite spatial support. Thus $Z(k)=Z(0)+O(|k|)$. With $h(k)=-\boldsymbol\sigma\cdot k\otimes I_3$ we obtain near the origin
\begin{equation}
 G(iu,k)=Z(k)^\dagger(h(k)-iu)^{-1}Z(k)+B(u,k),
 \label{eq:gs-pole}
\end{equation}
where $B$ has four continuous derivatives, the fourth H\"older continuous for every exponent $0<\alpha<1$.

\paragraph{One excitation and many excitations.}
To separate particles and holes we apply the spectral comparison of Sec.~\ref{sec:gs-soft} to $f(E/s)$ and $f(-E/s)$. In the protected region the elementary $\mathrm L$ vectors span the two one-excitation spaces together, with signed energy matrix $h(k)$ and identity Gram matrix by the canonical anticommutation relations. Field transport changes vectors and overlaps by $O(\lambda^{100})$. Thus one excitation contributes $Z^\dagger f(h/s)Z$ up to the $O_f(s^{10})$ spectral error. Outside that region both this expression and the free one-excitation contribution vanish.

The remaining odd states in the free window have at least three excitations. We bound their total contribution by summing squared norms after annihilating ordered pairs of low-energy modes. A state with $m$ such excitations is counted $m(m-1)$ times, independently of how small their energies are. These annihilators kill the vacuum, so we move them through the field by graded commutators. Only their restrictions to its support enter. A normalized plane wave restricted to radius $r$ has norm $O((1+r)^{3/2}n^{-3/2})$. The double graded commutator is odd, so the translate estimate bounds its squared norm by $O(n^{-6})$ per pair. At most $O((ns)^6)$ pairs contribute, giving total weight $O_f(s^6)$ uniformly in volume.

At $k=0$ take infinite volume at fixed $s$ before shrinking the test about $E=0$ with $f(0)=1$. The continuum weight vanishes, leaving a point mass of weight $Z(0)^\dagger Z(0)$, the coefficient of $i/u$ in Eq.~\eqref{eq:gs-pole}.

Taking the components of $\mathrm L^\dagger(k)$ and $\mathrm R^\dagger(k)$ in that order for $\widetilde{\mathcal O}_i(k)$ gives $Z=(I,0)$ by the anticommutation relations. At $k=0$ the zero-energy atom exhausts the $\mathrm{LL}$ spectral weight. Positivity confines the mixed measure to the same point, where the mixed equal-time anticommutator makes it vanish. The $\mathrm{RR}$ measure has no atom there and is even in $E$ since $\Theta$ exchanges addition and removal at $k=0$. Its weight on a shell $|E|\sim s$ is $O(s^6)$, giving a finite inverse second moment. Thus
\[
 \begin{aligned}
 G_{\mathrm{LL}}(iu,0)&=iI/u,\\
 G_{\mathrm{RR}}(iu,0)&=iu\big(A_R+o(1)\big),\\
 A_R&=\int E^{-2}\,d\mu_{\mathrm{RR}}(E)>0 .
 \end{aligned}
\]
The inequality follows from unit total weight in every normalized $\mathrm R$ direction. A pole and a zero coexist even though the determinant tends to a finite nonzero limit along this axis.

\paragraph{Regularity of the remainder.}
We now justify the regularity in Eq.~\eqref{eq:gs-pole}. Subtract the Weyl measure and use smooth dyadic shells $1/2\le|E|/s\le2$. In Eq.~\eqref{eq:gs-measure} the test is $s^{-1}f_{u/s}(E/s)$ with $f_v(z)=\chi(z)/(z-iv)$ for a smooth shell cutoff $\chi$. All $z$ derivatives are bounded uniformly in real $v$. On each low-energy shell the spectral error is $O(s^9)$ and the multiparticle term is $O(s^5)$. Fourier inversion with the time-transform bound gives $O_d(s^{-4-d})$ for joint derivatives of order $d$ in $(u,k)$, and $O_d(s^{-1})$ for $s\ge1$. Rescaling a ball of radius $s^{1+9/d}$ to unit size brings the low-shell derivative down to $O_d(s^5)$. Interpolating on the unit ball and rescaling back gives $C^{4,\alpha}$ norm $O(s^{5-(4+\alpha)(1+9/d)})$, summable for sufficiently large $d$.

\subsection{The obstruction to removing all propagator zeros}\label{sec:gs-obstruction}

Interactions can gap the fermions while leaving zeros that enter topological invariants of the propagator~\cite{Gurarie,YouWOX,XuXu}. We use Berry flux to test whether one can resolve the massless fermions with a propagator free of zeros, as required for a complete set of fields in Refs.~\cite{GS,GS2}. Take $\operatorname{rank}Z(0)=6$ and assume $\mathcal R(k)$ invertible for $k\ne0$. We show that a zero must then accompany the pole at $k=0$.

We split the fields into the six combinations in $\operatorname{ran}Z(0)^\dagger$ that couple to the pole and the remaining combinations in $\ker Z(0)$. Within the kernel each overlap vanishes at the origin, so the pole term is $O(|k|^2/\sqrt{|k|^2+u^2})$ and this block is continuous through the crossing.

On a small sphere at $u=0$ the first block in Eq.~\eqref{eq:gs-pole} is an invertible congruence of $h^{-1}$ plus a bounded term. Since the pole grows as $1/|k|$, the bounded term cannot change the Chern number of the positive eigenspaces. These have flux opposite to that of the occupied bands of $h$, of magnitude three. The off-diagonal blocks stay bounded and the inverse of the first block is $O(|k|)$. Eliminating it leaves the Schur complement
\[
 B_\perp+O(|k|),\qquad
 B_\perp=B(0,0)\big|_{\ker Z(0)}
\]
where the restriction projects on both sides. An invertible $B_\perp$ would make the positive eigenspaces of the complement extend through the center, with zero flux. Congruence preserves the positive bundle up to isomorphism. For $S^\dagger H S$ with $S$ invertible, applying $S$ and projecting onto the positive eigenspace of $H$ is injective on the positive subspace by positivity, and the dimensions agree by inertia. Thus the full Chern number would have magnitude three. But the positive eigenspaces extend over the rest of the torus by assumption, so Stokes' theorem forces zero flux. Hence $\ker Z(0)$ is nontrivial and $B_\perp$ singular.

To see the zero along any approach to $(0,0)$, eliminate the first block in $G-\zeta I$ for bounded complex $\zeta$. Its inverse is $O(|k|+|u|)$, leaving $B_\perp-\zeta I+O(|k|+|u|)$. The determinant of this complement converges uniformly on bounded sets to $\det(B_\perp-\zeta I)$. Counting roots on a small disk enclosing only the zero at $\zeta=0$ shows that an eigenvalue tends to zero while the pole eigenvalues diverge. In a single generation's parity sector the same argument gives one unit of flux if the fields resolve both spin amplitudes.

\subsection{The current and the Ward identity}\label{sec:gs-ward}

A zero need not represent a light charged particle. Its effect on screening depends on how we gauge the theory. In nonlocal bilinear formulations such as Rebbi's~\cite{Rebbi}, a pole in the kinetic operator can give wrong-sign vacuum polarization~\cite{CCP,Pelissetto}. Golterman and Shamir raised the corresponding concern for gauging an effective inverse propagator with poles~\cite{Ghost}. Differentiating the inverse propagator gives a vertex. Screening is determined by derivatives of the vacuum functional. An external field changes the parallel transport both in the hopping and in the interactions that rearrange the pairs. We therefore vary every occurrence of a gauge link in Eq.~\eqref{eq:mat-assembled}.

On a Euclidean time circle let $H_{\rm m}[U]=\sum_A\mathcal D_A[U]$ in lattice units and let $Q_{\rm site}(A_0)$ contract site charges with the temporal potential $A_0$. Write $\mathcal Z$ for the trace of the time-ordered evolution generated by $-H_{\rm m}[U]-iQ_{\rm site}(A_0)$. A periodic change of basis $g$ rotates spatial link endpoints and sends $A_0$ to $gA_0g^{-1}+i\dot g g^{-1}$. Cyclicity gives gauge invariance of $\mathcal Z$.

Use exponential coordinates for the links and linear ones for $A_0$. For source coordinates $r,s$ set $J_r=\partial_r(H_{\rm m}[U]+iQ_{\rm site})$ and $K_{rs}=\partial_r\partial_s H_{\rm m}[U]$. For the Euclidean counterpart of linear response~\cite{Kubo}, differentiate $-\log\mathcal Z$ twice. Time ordering at $\tau,\tau'$ gives
\begin{equation}
 \delta(\tau-\tau')\langle K_{rs}\rangle
 -\langle \mathrm T J_r(\tau)J_s(\tau')\rangle_c .
 \label{eq:gs-ward}
\end{equation}
Here $\mathrm T$ orders Euclidean times, $c$ denotes the connected part and the contact term accounts for the source dependence of the current. At zero background each spatial link derivative inserts $i$ times the oriented generator at every occurrence of that link. Two insertions on the same occurrence are symmetrized. Global $\mathrm{SU}(5)$ invariance makes the one-point function vanish. Differentiating gauge invariance once more gives the Ward identity that the full Hessian annihilates infinitesimal gauge variations. For $g=1+i\epsilon$ the null direction at zero background is $\delta U_{ji}=i(\epsilon_j-\epsilon_{j+\hat\imath})$, $\delta A_0=-\dot\epsilon$.

For complete multiplets of elementary fields or transported composites, the normalized two-point kernel and its inverse, where defined, transform covariantly at their endpoints. Thus $\partial G^{-1}=-G^{-1}(\partial G)G^{-1}$ can diverge at a zero while respecting the Ward identity. This vertex alone cannot determine screening. For the distinction between gauging an effective action and using a microscopic lattice current, compare Refs.~\cite{Ghost,Optical}. A gauge-invariant factor depending only on the external field cancels in normalized correlators but can change the Hessian of $-\log\mathcal Z$.

\subsection{Transverse screening in the reduced model}\label{sec:gs-transverse}

Current correlators can reveal light charged excitations missed by the fermion propagator~\cite{GiedtPoppitz,PSMatching,CGP}.\footnote{For the separation of light and mirror contributions and a comparison of two-dimensional models see Refs.~\cite{PoppitzShangSplit,Kik345}.} We probe the reduced model with an external field about identity links, taking zero temperature before infinite volume at fixed spacing and matter coefficients. A Weyl particle and hole give a logarithm in the polarization. If pairing broke the symmetry, we would also expect a constant transverse stiffness.

For $\operatorname{tr}_{\mathbf5}[(t^\alpha)^2]=1/2$ take $U_{y1}=\exp(i\beta_y t^\alpha)$ and all other links unity. The spatial current $j_1(y)$ is $\partial_{\beta_y}H_{\rm m}[U]$ at zero. For transverse momentum $q$ along axis 3 and volume $V=n^3$ write
\[
 J(q)=\sum_y e^{iqy_3}j_1(y),\qquad J(-q)=J(q)^\dagger .
\]
For positive excitation energies average the spectral measure over the two momentum signs,
\[
 \rho_{n,q}(dE)=\frac1{2V}\sum_{\pm}
 \langle J(\pm q)^\dagger{\bf1}_{dE}(H_0)J(\pm q)\rangle .
\]
Brackets denote the $H_0$ vacuum expectation. Let $\rho_q$ be the limit as $n\to\infty$ with allowed momenta tending to $q$. At Euclidean frequency $\omega>0$, inserting energy eigenstates in Eq.~\eqref{eq:gs-ward} gives the time-even response per unit volume
\[
 \Pi_{11}(\omega,q)=K_{\rm ct}(q)-\int_0^\infty
 \frac{2E\,\rho_q(dE)}{E^2+\omega^2},
\]
with contact term $K_{\rm ct}$. Set $D=\omega^2+q^2$ in lattice units. Summing squared charges gives $T_5=3(3/2+1/2)=6$ since the antisymmetric $\mathbf{10}$ has three times the fundamental index. Two derivatives in $\omega^2$ remove the contact term. A contribution $c_\Pi D\log(1/\sqrt D)$ would give $-c_\Pi/(2D)$, so we first test its coefficient. We prove as $D\to0$
\begin{equation}
 -2D\,\partial_{\omega^2}^{\,2}\Pi_{11}(\omega,q)
 =\frac{T_5}{12\pi^2}+O(D).
 \label{eq:gs-transverse}
\end{equation}
We then restore the frequency-independent terms to test for a Higgs mass.

\paragraph{Comparing currents at low energy.}
The bound for sums of odd fields does not apply to a current. Instead we write the spectral weight as a commutator. Currents have even fermion parity and commute on disjoint supports, so at any fixed time only a summable range of separations contributes appreciably. Set $\operatorname{ad}_H A=[H,A]$ and extend a smooth test $f$ supported in $[1/2,2]$ oddly to negative energies. At energy scale $s>0$ the spectral theorem gives
\begin{equation}
 \int f(E/s)\,\rho_{n,q}(dE)
 =\frac{\langle[J(-q),f(\operatorname{ad}_{H_0}/s)J(q)]\rangle}{2V}.
 \label{eq:gs-shell}
\end{equation}
Oddness supplies the opposite momentum in the second term. Translation invariance cancels the volume factor, leaving a sum over relative separations of local currents.

Choose dyadic $\lambda$ proportional to $s$ with $2s<\min(c_{\rm IR},1/64)\lambda$. Replace the dynamics and vacuum by those of $H_\lambda$ but keep the microscopic current. The factor $\eta_\lambda$ of Sec.~\ref{sec:gs-soft} absorbs derivatives of the hopping correction, so both interactions have uniformly bounded $J_{3000}$. For $r^{1/4}\ge C(1+|t|)$ with $C$ sufficiently large, restricting current evolution to radius $r$ thus costs $O\big(r^{-2999}+|t|r^{-746} +(1+|t|)r^6e^{-r^{3/4}/4}\big).$ Beyond separation $C'(1+|t|)^4$ take $r$ one third of the separation. At shorter distances use the current norms. The sum of commutator norms is then $O((1+|t|)^{12})$.

The Fourier weight $s\widehat f(st)/(2\pi)$ suppresses the tail $|t|>s^{-2}$ to $O_f(s^{60})$. At shorter times take $r=\lceil s^{-9}\rceil$, keeping the whole torus if smaller. Retaining only separations $O(r)$ and dynamics in comparable balls costs $O_f(s^{60})$.

Only generators meeting such a ball enter the commutator with its observables, so $D_\lambda$ changes expectations by $O(r^3\lambda^{100})$ times their norms. On the same balls the Hamiltonians differ up to constants by a hopping correction of norm $O(r^3\lambda^{R-8})$ by eight integrations by parts. Duhamel's formula and summing over separations give error $O_f(r^6\lambda^{100}+r^6s^{-2}\lambda^{R-8})=O_f(s^{46})$ uniformly in momentum and volume, using finitely many derivatives of $f$. The spatial bound and convergence of local expectations also give the volume limit for each smooth test of compact support away from zero.

\paragraph{The light particle and hole.}
In this window the projection onto the complementary vacuum reduces currents acting only on that sector to scalars. Bilinears with just one soft field vanish by parity. Only $\mathrm L$ hopping can create a particle and hole. For soft momenta $\mathbf k$ and $\mathbf p=\mathbf k+q\hat e_3$ its vertex is $-F_{\rm kin}'(k_1)\sigma_1 t^\alpha$, since every link along a straight hop on axis 1 sees the same transverse phase. Write $k=|\mathbf k|$, $p=|\mathbf p|$. On the shell $k+p\le2s$, so $F_{\rm kin}'(k_1)=1+O(s^R)$. At most $C(ns)^3$ antiperiodic momenta contribute. Thus the free weight is $O(s^3)$ uniformly in volume. A smooth majorant on a wider shell gives the same bound for $\rho_{n,q}$.

With Weyl projections $P_\pm(\mathbf k)=(1\mp\boldsymbol\sigma\cdot\hat{\mathbf k})/2$, Eq.~\eqref{eq:gs-shell} in infinite volume gives, up to $O_f(s^{46})$,
\[
 T_5\int\frac{d^3\mathbf k}{(2\pi)^3}
 f\big((k+p)/s\big)
 \operatorname{tr}\big[P_+(\mathbf p)\sigma_1P_-(\mathbf k)\sigma_1\big].
\]
Rotation by $\pi$ about axis 1 equates the two momentum signs. The azimuthal average of the trace is $(1+\hat k_3\hat p_3)/2$. For $Q=|q|>0$ set $E=k+p$ and $b=p-k$. At fixed $k$, $p\,dp=kQ\,d\cos\vartheta$ with $\vartheta$ the angle between $\mathbf k$ and the momentum transfer, and $dk\,dp=\tfrac12\,dE\,db$. Thus $E\ge Q$, $|b|\le Q$ and the azimuthally integrated volume element is $\pi kp\,dE\,db/Q$. Using $kp+k_3p_3=(E^2-Q^2)(1+b^2/Q^2)/4$ and integrating over $b$ gives the free Weyl spectral measure
\[
 \rho_q^{\rm W}(dE)=\frac{T_5}{24\pi^2}(E^2-Q^2)_+\,dE .
\]
Here the positive part enforces the pair threshold $E\ge Q$. At $q=0$ the spin average $2/3$ gives the same formula.

\paragraph{Summing the energy shells.}
To control high energies as we sum the shells we use the first moment. Only overlapping terms enter
\[
 \int E\,\rho_{n,q}(dE)
 =\frac{\langle[J(-q),[H_0,J(q)]]\rangle}{2V}\le C .
\]
Together with the low-energy bound this gives the volume limit at fixed $\omega>0$. Above a fixed small energy the differentiated kernel $8DE/(E^2+\omega^2)^3$ gives $O(D)$ by the first moment for $\rho_q$ and direct integration for $\rho_q^{\rm W}$. Below it use a smooth dyadic partition. On $E=sz$, $1/2\le z\le2$, the kernel and each fixed number of $z$ derivatives are $O(Ds^{-5})$. The $O_f(s^{46})$ errors therefore sum to $O(D\sum_s s^{41})=O(D)$ uniformly as $\omega,Q\to0$. Finally,
\[
 \int_Q^\infty\frac{E(E^2-Q^2)}{(E^2+\omega^2)^3}\,dE
 =\frac1{4D},
\]
which proves Eq.~\eqref{eq:gs-transverse}.

\paragraph{The logarithm in the transverse response.}
Frequency derivatives would miss a further $q^2\log|q|$ term. To exclude it, subtract the response of the Weyl measure with a smooth ultraviolet cutoff $\chi_{\rm uv}(E)$ of compact support equal to one near zero. We show the difference is $C^2$.

At $E=sz$ the undifferentiated spectral kernel is $s^{-1}$ times $2z/[z^2+(\omega/s)^2]$, with shell derivatives in $z$ bounded uniformly in $\omega/s$. Thus the shell difference is $O(s^{45})$.

In Eq.~\eqref{eq:gs-shell} each momentum derivative inserts one separation. For finite-range $H_0$ the sum of commutator norms with $j$ insertions is bounded by $C_j(1+|t|)^{3+j}$ as in Sec.~\ref{sec:gs-pole}. After $l$ frequency derivatives the Fourier kernel is bounded by $C_{l,a}s^{-l}(1+s|t|)^{-a}$ for arbitrarily large $a$. Time integration gives $O(s^{-4-j-l})$ for $s\le1$. The Weyl shell is $s^2$ times a smooth function of $(\omega/s,q/s)$ with bounded derivatives since the cutoff avoids $z=0$. Fourth derivatives of the difference are thus $O(s^{-8})$. A centered second difference with step $s^{53/4}$ and its fourth-derivative error are both $O(s^{(45-8)/2})$, summable over shells.

For $s\ge1$ the time integral gives $O(s^{-1-l})$, again summable. The contact term is a finite Fourier series by finite range. The remainder is consequently $C^2$ and even in $q$ and $\omega$, hence a constant plus $O(D)$.

For the subtracted Weyl term use $E^2-q^2=(E^2+\omega^2)-D$ to obtain
\[
 \begin{aligned}
 &-\frac{T_5}{12\pi^2}\int_Q^\infty
 \frac{\chi_{\rm uv}(E)E(E^2-q^2)}{E^2+\omega^2}\,dE\\
 &\qquad=\mathrm{const.}+\frac{T_5}{12\pi^2}D\log(1/\sqrt D)+O(D).
 \end{aligned}
\]
The logarithm comes from integrating $E/(E^2+\omega^2)$ down to $Q=|q|$. Write $C_0$ for the sum of the two constants.

\paragraph{Static transverse response.}
A Higgs mass would leave a nonzero transverse stiffness as $\mathbf q\to0$, even though the longitudinal response vanishes~\cite{SWZ}. To compare directions replace $qy_3$ by $\mathbf q\cdot y$ in $J$. In the unique finite-volume vacuum the static response per volume is
\[
 \Pi^{(n)}_{11}(0,\mathbf q)=K_{\rm ct}^{(n)}(\mathbf q)
       -2\int_{0^+}^\infty\frac{\rho_{n,\mathbf q}(dE)}{E}.
\]
Continuity at zero momentum would thus rule out the mass by the longitudinal Ward identity~\cite{Mastropietro}. We must show that $1/E$ is uniformly integrable.

Equation~\eqref{eq:gs-shell} and the comparison hold in every direction. The vertex stays bounded since the phase sum along a hop of length $l$ has modulus at most $l$ and the first absolute hopping moment is finite. Counting particle--hole pairs again gives $\rho_{n,\mathbf q}([s,2s])\le Cs^3$ at small $s$, bounding the contribution below $\eta$ by $O(\eta^2)$ uniformly in $n,\mathbf q$. The first spectral moment bounds that above $\Lambda$ by $O(\Lambda^{-2})$.

Between smooth cutoffs the summable commutator bound gives convergence along every sequence of allowed momenta tending to $\mathbf q$. The contact term converges by finite range and convergence of local expectations. Removing the cutoffs gives continuity at zero momentum. The same bounds apply to $2E/(E^2+\omega^2)\le2/E$ and identify $C_0$ with this static value.

For nonzero allowed $\mathbf q=q\hat e_1$ the potential is a periodic lattice gradient. The Ward identity following Eq.~\eqref{eq:gs-ward} makes its response zero. Thus the sequence $\mathbf q=2\pi\hat e_1/n$ fixes $C_0=0$. Taking infinite volume at fixed momentum and then sending the transverse momentum to zero gives
\begin{equation}
 \lim_{q\to0}\Pi_{11}(0,q\hat e_3)=0 .
 \label{eq:gs-static}
\end{equation}
This excludes a Higgs mass from pairing in the external-field response. A uniform twist on a finite torus need not be pure gauge.

The transverse response along the chosen axis is therefore
\[
 \Pi_{11}(\omega,q)=
 \frac{T_5}{12\pi^2}(\omega^2+q^2)
 \log\frac1{\sqrt{\omega^2+q^2}}+O(\omega^2+q^2).
\]
The remaining $\omega^2$ and $q^2$ coefficients need not agree. The embedded simple factors have the same generator normalization and hence $T_2=T_3=6$. For hypercharge (Sec.~\ref{sec:compact-a}), $\operatorname{tr}_{\mathbf5}Y^2=5/6$ rescales $T_5$ by $5/3$, giving $T_Y=10$.

\subsection{A physical current with dynamical gauge fields}\label{sec:gs-physical}

Restoring dynamical links and Gauss's law changes both the probe and the test. On the finite sequence of Sec.~\ref{sec:compact-b} the spectrum is discrete. We test the integrated spectral weight of the current near selected particle--hole energies against the same squared charges that fixed the logarithm in the reduced model. For either gauge group we vary only the matter term $nH_{\rm m}[\rho U]$, now in box units.

\paragraph{Choosing a color direction.}
A fixed non-Abelian direction would violate Gauss's law. To construct one that rotates with the links, choose a tree of paths from the origin along positive axes in a fixed order. Transporting all fields back along the tree reduces gauge transformations to a common rotation at the root.

Take the five-dimensional holonomy $d$ of the straight loop from the root around axis 2. For a simple factor $f$ project $(d-d^\dagger)/(2i)$ onto its traceless Hermitian block, giving $Z_d$. Let $|\cdot|$ denote the Euclidean norm of coefficients in generators of fundamental trace normalization $1/2$. We regularize the direction at the scale $x^{2/3}$ of constant non-Abelian potentials. At identity links a line strength is proportional to the squared length of the generator. We therefore divide the measured strength by the mean squared length of our source in the physical vacuum $\Omega$,
\[
 Q_{\rm src}=Z_d/\sqrt{x^{4/3}+|Z_d|^2},\qquad
 \mathcal N_{\rm src}=\langle |Q_{\rm src}|^2\rangle .
\]
For hypercharge take $Q_{\rm src}=Y$ with coefficient one in the basis $Y$, so $\mathcal N_{\rm src}=1$.

In the tree frame left-multiply link $(y,2)$ by $\exp(i bF(y)Q_{\rm src}/n)$ and undo the frame rotation. Differentiate the matter term once and twice in $b$ at zero, holding tree transports and $Q_{\rm src}$ fixed. The resulting $J_F,K_F$ preserve Gauss's law. At wave number $Q=0$ use $F=1$. At $Q=2\pi$ add the integrated spectral weights for $F=\cos(2\pi y_1/n)$ and $\sin(2\pi y_1/n)$, equivalent by the parallelogram law to averaging over the two signs of momentum transfer. The tree has a fixed root, so we sum over all final momenta.

\paragraph{Sign of the response and integrated spectral weights.}
Positivity of the physical spectral measure fixes the sign of a subtracted response. Let $\rho_{\rm phys}$ be the positive-energy measure of $J_F\Omega/\sqrt{\mathcal N_{\rm src}}$, summed over profiles at fixed $Q$. The vacuum response to $b$ has the form of Eq.~\eqref{eq:gs-ward} with physical intermediate states. At box frequency $u>0$ ($u/n$ in lattice units) and $s=u^2$,
\begin{align}
 \Pi(u)&=\frac{\sum_F\langle K_F\rangle}{\mathcal N_{\rm src}}
 -\int\frac{2E\,\rho_{\rm phys}(dE)}{E^2+s},
 \label{eq:gs-physical}\\
 -2(s+Q^2)\partial_s^2\Pi(\sqrt s)
 &=8(s+Q^2)\int\frac{E\,\rho_{\rm phys}(dE)}{(E^2+s)^3}\ge0 .
 \label{eq:gs-sign}
\end{align}
This removes the contact term and terms linear in $s$. A term $-C(s+Q^2)\log(s+Q^2)/2$ gives $C$ in Eq.~\eqref{eq:gs-sign}, as does spectral density $C(E^2-Q^2)_+/2$. For uniform hypercharge the static response vanishes exactly. A central translation of the links absorbs the source while preserving plaquettes, Haar measure, electric energy and Gauss's law.

Positivity alone cannot tell us how much charged matter contributes. For comparison, three free Weyl generations give $(T_5,T_Y,T_2,T_3)=(6,10,6,6)$. Moving a fermion from the negative band at $p\in\pi(2\mathbb Z+1)^3$ to the positive band at $p'=p\pm Q\hat e_1$ costs $|p|+|p'|$. Tracing $\sigma_2$ between the bands gives
\[
 w(p,p')=\tfrac12\left(1+\frac{p\cdot p'-2p_2p'_2}{|p||p'|}\right).
\]
Summing $w$ over a shell gives $A$ per sign and predicted strength $T_f A$. Through energy $21.5$ one need only enumerate components $\pm\pi,\pm3\pi$ since $\pi(\sqrt{27}+\sqrt3)>21.5$. For example, at $Q=2\pi$ the lowest line for positive transfer has $p_1=-\pi$, $p_2,p_3=\pm\pi$, hence $w=1/3$ four times. Grouping by energy gives multiplicities $m$ per sign and spin sums $A$,
\[
\begin{array}{c|c|r|c}
 Q&E&m&A\\\hline
 0&2\pi\sqrt3&8&16/3\\
 0&2\pi\sqrt{11}&24&16\\
 2\pi&2\pi\sqrt3&4&4/3\\
 2\pi&\pi(\sqrt3+\sqrt{11})&8&4(1+3/\sqrt{33})\\
 2\pi&2\pi\sqrt{11}&8&40/11
\end{array}
\]

We test the first four rows. The second uniform line enters the energy window of Eq.~\eqref{eq:compact-hierarchy} only after the first halving of the spacing. The last row locates the next line at $Q=2\pi$. For each tested line let $B$ be the integrated spectral weight in a bin of half-width $.05$ about the listed energy, summed over profiles and all final momenta before normalization. We prove
\begin{equation}
 \left|\frac{B}{12\pi^2 A\,\mathcal N_{\rm src}}
 -\frac{T_f}{12\pi^2}\right|
 \le\begin{cases}
 .00026 & Q=0,\\
 .00075 & Q=2\pi .
 \end{cases}
 \label{eq:gs-coefficient}
\end{equation}
This allows errors $.009$ in either endpoint, $.004$ in $B$ and $.0001$ relative in $\mathcal N_{\rm src}$. Even with these errors on both spectra we resolve a change of $1/2$ in $T_f$. The test leaves the full frequency dependence and pure gauge running undetermined.

To compare a discrete line with the continuum we choose a smooth weight giving the same result for both in the free theory. For $E\ge Q$ put
$z=(E^3/3-Q^2E+2Q^3/3)/(16\pi^2)$, so $(E^2-Q^2)dE/2=8\pi^2 dz$. A kernel of area $3A/2$ in $z$ gives continuum weight $12\pi^2 AC$ and reproduces the free discrete weight at $C=T_f/(12\pi^2)$ if it equals one on the selected line and zero on the others. Convolve interval indicators in $z$ with a smooth probability density supported in $[-.002,.002]$. In table order use
\[
 [.5,8.5],\ [9.5,19.35],\ [.05,2.05],\ [2.1,5.65].
\]
In rows two and four add multiples of the smoothed indicators of $[10,17]$ and $[2.3,5.2]$ respectively to reach the stated area. Each kernel lies between zero and four, equals one on the enlarged bin and vanishes below $Q$ and above $16$ in energy ($20.95$ for row two). Equation~\eqref{eq:gs-coefficient} also holds for these weights.

\subsection{Bounds for the physical response}\label{sec:gs-bounds}

To prove Eq.~\eqref{eq:gs-coefficient} we first compare the state created by the current with the particle--hole pairs at identity links, retaining the fluctuating $Q_{\rm src}$. We then bound how much of each line's strength can leave its bin. A link derivative can insert the largest register angular momentum $q_b$. Even a small admixture of high matter energies could then change a line strength. We control this admixture on both sides of each matrix element.

\paragraph{The current at fixed links.}
We first isolate the matter states responsible for the lines. Let $H$ be the identity-link matter excitation operator in box units with the protected dispersion of Sec.~\ref{sec:matter-c} and the second copy removed as in Sec.~\ref{sec:matter-f}. Write $v_0$ for its singlet vacuum and set $T=(1+H)^{1/2}$. The current preserves the active block containing $\Omega$ (Sec.~\ref{sec:band-c}). There set $p={\bf1}_{H\le h}$ and $P=1-p$. We take $(h,E_{\rm cut})=(16.34,16)$ on the coarsest lattice and $(21.5,20.95)$ thereafter. The margin above the physical energy cutoff $E_{\rm cut}$ lets us bound the admixture of states in $P$.

The matter gap exceeds one. Only free $\mathrm L$ occupations vary in $p$ since the complementary gap is at least $.995n\gamma$. For fixed generator and profile let $J_0$ be the microscopic derivative at identity. The vector $pJ_0v_0$ contains just the listed lines through $h$. Along the differentiated hop $F$ is constant and the momenta have equal second components, so the vertex is the velocity times $F$. Through box momentum 100 and its shifts, errors in the linear dispersion and derivative are below $10^{-3000}$ (Sec.~\ref{sec:matter-b}). No other term connects two soft $\mathrm L$ modes. The vacuum mean vanishes by $\mathrm{SU}(5)$ symmetry, also for $Y$.

To allow for fluctuations consider arbitrary left variations of norm $\le1/n$ in the defining representation. Write $J(B)$ for the matter derivative at $B_\ell=\exp(iY_\ell/n)$, $\rho_B\ge\max_\ell\|Y_\ell\|$, and $\Delta J=J(B)-J(1)$. With $\|O\|_H=\|T^{-1}OT^{-1}\|$ we need
\begin{align}
 \|J(1)\|_H&\le10^{180},&
 \|\Delta J\|_H&\le10^{285}\rho_B,\nonumber\\
 \|p\Delta Jp\|&\le10^{165}\rho_B,&
 \|J_0p\|&\le10^{41}n^{3/2}.
 \label{eq:cur-bounds}
\end{align}
Only the last bound requires our profiles. Integrating along the exponential gives the two difference bounds with $\rho_B^2$ in place of $\rho_B$ for the remainder after linearizing the Hamiltonian.

To control a single charge insertion, undo the ordinary rotation as in Sec.~\ref{sec:band-c}. Only a failure of the local test for constant registers requires the full charge bound of order $q_b$. Set $a_c=236001\delta$, $V(r)=(2r+1)^3$, $r=1166\cdot10^9$. Each core has $C\le5.46\cdot10^{36}$ path positions, with $4a_c C<.3332$. For $\|T\psi\|\le1$ the probabilities of failing the test for constant registers within radius $r$, averaged over orientations and summed over translates, total at most $20V(r)/(n\delta)$. To apply this bound after a density insertion we use the unrotated density divided by $4a_c$, a contraction preserving these tests. We bound the error of replacing the physical core below. Filling the free modes with their joined vacuum leaves the tests unchanged, allowing the joined register penalty. The charge norm is bounded by $2\cdot10^{13}$ on success and $7q_b$ on failure. At fixed path position the squared charge norms thus sum to less than $10^{87}q_b^2/n$. Separate failures at both ends and otherwise use success at one end. Including axial terms bounds $\|J(1)\|_H$ by
\[
 12a_c C\left[4\cdot10^{20}n^3+
 \frac{280q_bV(r)}{n\delta}\right]+2\cdot10^{30}n^3<10^{180}.
\]

To bound $\Delta J$, differentiate a transported density $W O W^\dagger$ with $W=\mathsf W_{j,\pi}^\dagger$ in Eq.~\eqref{eq:mat-assembled}. This gives a commutator with a transported charge. In
$W O W^\dagger-O=(W-1)O+WO(W^\dagger-1)$
telescope from the end opposite the first charge, placing each charge on an external vector with or without a density insertion. Changing the transported generator itself costs at most $2C\rho_B/n$ in defining norm. Cauchy--Schwarz on the translated arrays bounds the coefficient of $\rho_B$ by $600a_c(C/n)^2 10^{87}q_b^2<10^{285}$ including both placements and the three generations. On $p$ the constant-register estimate and Eq.~\eqref{eq:mat-occ} bound each external charge by $2\cdot10^{13}$ since $10^3q_b n^{3/2}d_{\rm occ}<10^{-30}$. This gives $2400n^2a_c C^2(2\cdot10^{13})^2<10^{165}$. Even with full charges the core replacement and tail add less than $10^{145}$ by multiplying $600n^2(7q_b)^2$ by $10^{-310}C^2+10^{-620}(10^{116})^2$. The axial second moment costs less than $10^{60}n^2$ by Sec.~\ref{sec:matter-b}.

For $\|J_0p\|$ the centered core sum costs at most $10^{36}n^{3/2}$ (Sec.~\ref{sec:band-c}), since the profile preserves the multiplicity bound $2V(r)$ on register excitations and created pairs. The axial part $J_a$ has one-particle norm below $10^4$. The same double commutator estimate gives $\|[J_a,[H,J_a]]\|\le10^{14}n^4$. The unit gap bounds the centered norm on the vacuum by $10^8 n^2$. To pass to $p$ remove the axial rows and columns meeting free labels through 100. This costs below $10^{15}$ by rank $2\cdot360\cdot69^3$. The rest acts independently of those occupations.

\paragraph{A bound from a uniform twist.}
A uniform twist keeps the links flat. If the current coupled too strongly to excited states, mixing them into the vacuum would lower its energy under the twist. For a uniform current we can therefore sharpen the bound to $\|T^{-1}J_0p\|\le2\cdot10^{83}$. Twist by total angle $t=10^{-245}$ about any generator of defining norm at most one. By Eq.~\eqref{eq:flat-minimum} and positivity in Eq.~\eqref{eq:spin-sea} the shifted minimum is at least $-10^{-340}$ relative to identity. Test on $v_0-tu$ with $u=T^{-2}J_0v_0$, $Y_0=\|Tu\|$. The unperturbed energy is at most $t^2Y_0^2$ and the linear cross term is $-2t^2Y_0^2$. Dividing by $t^2$ and using Eq.~\eqref{eq:cur-bounds} gives
\[
 \begin{aligned}
 Y_0^2&\le10^{165}+10^{150}+1+2\cdot10^{285}tY_0\\
 &\quad+(10^{180}t+10^{285}t^2+10^{-340})Y_0^2.
 \end{aligned}
\]
Thus $Y_0<10^{83}$. Removing and restoring the free rows extends the bound to $p$ since soft excitations only increase the remaining energy denominator.

\paragraph{Normalization of the source.}
The normalization must stay appreciable even for holonomies close to unity. For $\mathrm{SU}(k)$ put $l=k^2-1$. In the matrix vacuum of Sec.~\ref{sec:spin-matrix-gap} the constant potential on axis 2 in units of $x^{2/3}$ is $cX_2$, $c=k^{-1/6}(g_{0f}/x)^{2/3}>.48$. Set $F_*=cX_2/\sqrt{1+c^2|X_2|^2}$, $m_*=\langle|F_*|^2\rangle$. The Gaussian trial energy $9l/8$ and rotational invariance bound mean squared momentum on this axis by $3l/4$. Integration by parts gives
\[
 c[l-(l+1)m_*]\le\langle\operatorname{div}F_*\rangle
 \le\sqrt{3lm_*},
\]
using $\operatorname{div}F_*=c(l-|F_*|^2)\sqrt{1-|F_*|^2}$. Here $\operatorname{div}$ acts on $X_2$. Hence $m_*>.145$ for $l=3,8,24$.

To compare with the physical vacuum let $d_i$ be the three root holonomies. Use the Frobenius norm in the $\mathbf5$ for both the holonomies and the local curvature,
\[
 D=2\Big(\sum_i\|d_i-1\|_{\rm F}^2\Big)^{1/2},\qquad
 S=\Big(\sum_p\|1-U_p\|_{\rm F}^2\Big)^{1/2}.
\]
By Secs.~\ref{sec:spin-e} and~\ref{sec:sm-b} the constant triple and transverse coordinate $z$ have root mean squares at most $1000\sqrt x$ and $n^2$ on the retained component, with discarded norm below $10x^{.59}$. The three edge-disjoint loops differ from their constant-field values by at most $\sqrt{6n}\,x|z|$ in joint Frobenius norm. Thus $\|D\Omega\|<5000\sqrt x$. The sine differs from its argument by at most the squared angle and the projection removes linear hypercharge. Using the Lipschitz constant $10^3 x^{-2/3}$ and the bounded-test comparison there,
\[
 |\mathcal N_{\rm src}-m_*|\le
 10^9 n^{5/2}x^{1/3}+11x^{.04}<.005.
\]
Thus $\mathcal N_{\rm src}>.14$.

\paragraph{Fluctuating links.}
We next bound the link errors seen by low-energy final states. Let $\phi$ be any unit vector in the spectral subspace of the physical excitation operator $H_{\rm phys}$ through $E_{\rm cut}$. Restoring the subtractions in Eq.~\eqref{eq:compact-H} gives gauge energy below $64000 n^4$ by the matter row sums ($10^4$ per cell in lattice units). Hence $\|S\phi\|\le250 n^{3/2}x,\quad \|\nabla\phi\|\le10^4 n^{3/2}/x$ in the original frame, using $.022x^2<e_f<.06x^2$ and magnetic energy at least $16n S^2/(12x^2)$.

In the tree frame each link differs from identity, or $d_i$ on a seam, by at most $6nS$, with summed error $35n^3 S$. Exchange adjacent path steps across strips and wrapping rectangles. At most $6n^2$ faces enter per link with multiplicity at most six there, and $12n^4$ exchanges overall. A face occurs at most $100n^2$ times since off the seams one coordinate is fixed by the added step. Cauchy--Schwarz gives both bounds. Moving the root similarly gives $|D-D_{\rm av}|\le10^4 n S$ with $D_{\rm av}$ the root mean square over translations.

On the vacuum side we need stronger control of rare large fluctuations. Use a cutoff $\theta$ equal to one for $D\le d_*=10^{-205}$, $S\le s_*=10^{-288}$, tapering by squared linear factors to zero at twice either threshold. We show $\|{\bf1}_{\theta<1}\Omega\|<10^{-400}$. For invariant Lipschitz $f$ the vacuum equation gives
\[
 \langle f\Omega,H_{\rm phys}f\Omega\rangle
 \le .03 n x^2\| |\nabla f|\Omega\|^2.
\]
Use four such functions rising linearly in turn across equal subdivisions from $s_*/2$ to $s_*$. By $|\nabla S|\le10^6$ the magnetic lower bound minus $64000n^4$ gives a ratio of successive tail norms below $10^{20}x^2/s_*^2$ per rise. For the holonomies we average over roots before applying the vacuum equation to reduce the gradient cost. We have $\|D_{\rm av}\Omega\|<6000\sqrt x$ and $|\nabla D_{\rm av}|^2\le10^4/n$ by Cauchy--Schwarz over parallel lines. Use 256 rises from $d_*/4$ to $d_*/2$. The initial tail norm is below $.1$, so the physical gap $.1x$ (Secs.~\ref{sec:spin-e} and~\ref{sec:sm-b}) bounds the left side below by $.099x\|f\Omega\|^2$. The ratio per rise is below $.008$, proving the claim.

To apply the uniform twist bound, spread the winding by rotating matter at $y$ by $R_y=\exp(-i\sum_i y_i b_i/n)$, with $0\le y_i<n$ and $b_i$ the traceless part of $(d_i-d_i^\dagger)/(2i)$ in the full $\mathbf5$. This retains the hypercharge component for the subgroup. In $B_{y,i}=R_y U^{\rm tree}_{y,i}R_{y+\hat i}^\dagger$ the seam cancels to first order with error $100D^2$. Thus on the cutoff support $\|Y_{y,i}-b_i\|\le10^4(nD^2+n^2S)$ and we take $\rho_B=2D+10^4 n^2 S<10^{-186}$. Write the matter term as $H+V$, including the removal of protection in $V$. By Eq.~\eqref{eq:cur-bounds}, $\|V\|_H<.0011$ there and
\[
 \begin{aligned}
 \|T^{-1}Vp\|&\le 10^{-200}+6\cdot10^{83}D+5\cdot10^{184}nD^2\\
 &\quad+10^{22}n^4S+5\cdot10^{285}\rho_B^2 .
 \end{aligned}
\]
The first term covers removal of protection (Sec.~\ref{sec:matter-f}). The term linear in $D$ uses the uniform twist estimate for each axis. For plaquette errors we sum link distances first. At one edge the lattice derivative on $p$ costs at most $10^{16}$ by $48a_c C\cdot2\cdot10^{13}$ (one translate per position) plus the axial absolute first moment, below $10^{10}$ by Parseval with two derivatives. Allow a factor 100 for the logarithm. By the bound on $\|S\phi\|$, using $S^2\le2s_* S$ here, we get $\|T^{-1}\theta Vp\phi\|\le R_*=2\cdot10^{-121}$.

\paragraph{Projection in the fluctuating field.}
The change of frame also costs electric energy. To bound it, pull $P$ and $|\xi\rangle\langle v_0|$ for unit $\xi\in p$ back to the original frame. The square root of the sum of squared first derivative norms is at most $10^{45}n^2$, the sum of repeated derivative norms at most $10^{205}n^{6.5}$. A derivative is a commutator with site charges of defining speed at most three per path occurrence. For link $\ell$ there are $m_\ell$ occurrences, at most four per site, with $\sum_\ell m_\ell\le6n^4$. On $p$ the overlap argument applied to charges bounds the centered register sum for unit speeds by $10^{40}\sqrt{m_\ell}$, including $4n^{3/2}d_{\rm occ}$ times the full norm on restoring the vacuum. For the fermions use the unit gap and double commutator, counting only overlapping sites. For site norm $3\cdot10^6$ the squared centered norm per occurrence is below
\[
 8n(3\cdot10^6)^2[16\cdot10^4+24a_c(2V(1037000010))^2]
 <10^{84}.
\]
Here each hop has two ends, each core receives at most four hits per site and each site meets at most its volume in cores. The $10^{-620}$ tail adds less than one even with the full support squared. Removing and restoring free rows costs below $10^{16}$. Sum over both placements and 24 directions. The gradient bound includes $v_0$ since the mean charge vanishes. For the second derivative use $10^{133}n^3$ for the unrestricted generator and its derivative and Cauchy--Schwarz on the first derivatives.

We can now bound high-energy matter components. Write $\Omega=f_0v_0+\eta$ in the rotated frame, $\eta\perp v_0$ pointwise. For the vacuum and final states we claim
\begin{equation}
 \|T\theta\eta\|\le8R_*,\qquad
 \|T\theta P\phi\|\le200R_*.
 \label{eq:cur-proj}
\end{equation}
Compare a physical $\psi$ supported on the cutoff with $|\psi|v_0$, also physical. Taking the pointwise norm cannot increase the bare gradient energy and restoring the singlet costs at most $nx^2(10^{45}n^2)^2\|\psi\|^2$. By minimization the gauge form including subtractions is thus bounded below by $-.002$ there. For $\psi=\theta\Omega$ the vacuum contribution of $V$ cancels against the trial up to terms quadratic in $\theta\eta$. The mixed term uses $R_*$ since $|f_0|\le|\Omega|$ pointwise. With $a_*=\|\sqrt H\theta\eta\|$, this leaves
$.996a_*^2\le3R_*a_*+10^{-10}R_*^2$
by the unit gap, including the frame cost and the cutoff energy on the vacuum tail.

For the final states set $B_*=\sup_\phi\|\sqrt H\theta P\phi\|$ through energy $E_{\rm cut}$. The form on $\theta P\phi$ is at least $.998\|\sqrt H\theta P\phi\|^2$. We commute $H_{\rm phys}$ through $\theta$ by integration by parts and then through $P$. The $P H_{\rm phys}\phi$ term costs $(E_{\rm cut}/h) B_*^2$ by the supremum, the matter commutator at most $1.04R_*B_*$ since it connects $p$ to $P$. Electric commutators and cutoff energy cost at most
\[
 (10^{52}n^{4.5}x+10^{210}n^{7.5}x^2+10^{592}nx^2)B_*,
\]
using $|\nabla\theta|^2\le10^{592}\theta$ and the original gradient bound on $\phi$. Thus $(.998-E_{\rm cut}/h)B_*\le1.1R_*$, proving Eq.~\eqref{eq:cur-proj}.

\paragraph{Line strengths and leakage between bins.}
We first bound the error in the state created by the current. Through $E_{\rm cut}$ approximate $J_F\Omega$ by
$\Psi_F=f_0\sum_a Q_{\rm src}^a pJ_{0a}v_0$,
where $Q_{\rm src}^a$ are the source components and $J_{0a}$ is $J_0$ for generator $a$. This contraction enforces Gauss's law. In $\langle\phi,J_F\Omega-\Psi_F\rangle$ the tail contributes less than $10^{-100}$ by the unrestricted norm $10^{128}n^3$. On $\theta=1$ the identity-link terms containing $P\phi$ or $\eta$ contribute at most $208R_*10^{41}n^{3/2}+1600R_*^2 10^{180}$ per color. Changing links adds at most $10^{-186}(10^{166}+10^{289} R_*)$ by Eq.~\eqref{eq:cur-bounds}, including rotation of the direction by $\le4D\le4\cdot10^{-205}$. Summing over colors, the error projected through $E_{\rm cut}$ is below $.001$ in norm.

To locate this weight in energy, index the distinct shell energies at fixed $Q$ by $j$ and write $\xi=\xi_{jaF}={\bf1}_{\{E_j\}}(H)J_{0a}v_0$ for the shell component at generator $a$ and profile $F$. Its norm is at most 13 by the spin sums. Before projecting onto root singlets, commute the Hamiltonian through $Q_{\rm src}^a|\xi\rangle\langle v_0|$ acting on $\Omega$. The identity-link matter term gives $E_j$ times this vector. The remaining terms therefore bound its energy width about $E_j$. Their sum has norm per unit $\xi$ below
\[
 \begin{aligned}
 &10^{39}(n^3\sqrt x+n^{6.3}x)+10^{70}n^{4.5}x\\
 &\quad+10^{286}n^{10}x^2+10^{12}n^2 x^{1/3}<10^{-20}.
 \end{aligned}
\]
The first term follows by telescoping transports from the low-energy vector with the single-edge bound and summed link distance $27n^2D+35n^3S$ including the rotations. The next two terms use the frame derivatives. The source derivatives cost $10^3x^{-2/3},10^5x^{-4/3}$ on each of $n$ links. Use $\|\nabla_\ell\Omega\|\le10^4/x$ by translation invariance and the first frame bound for the mixed term.

Even with endpoint errors the weights are constant within $.04$ of each line. Dividing the residual by this distance bounds the norm outside that interval. The spectral theorem thus gives norm error at most $2\cdot24\cdot4\cdot13\cdot10^{-20}/.04$ even for square roots of the smooth kernels.

For each tested shell the band trace and velocity bound give
\[
 \sum_F\langle\xi_{jaF},\xi_{jbF}\rangle
 =\delta_{ab}T_f A(1+\varepsilon_j),
\]
where $A$ is the tabulated spin sum. The color trace gives $\delta_{ab}T_f$. Since $(F_{\rm kin}')^2$ differs from one by at most $3\cdot10^{-3000}$, we have $|\varepsilon_j|<10^{-2999}$. Contracting with the source in $\Psi_F$ thus multiplies the fixed-generator weight by $\int|Q_{\rm src}|^2|f_0|^2$, within $(8R_*+10^{-400})^2$ of $\mathcal N_{\rm src}$. Since $\sqrt{\mathcal N_{\rm src}}>.37$ and the square roots of the kernels are bounded by two, allow normalized vector error $b=.008$ per profile or $.01136$ for the transverse pair. Including measurement errors and allowing $T_f\le11$ gives coefficient error at most
\[
 \frac{.004/.14+2\sqrt{11A}\,b+b^2+.00013+.0011A}
 {.9999\cdot12\pi^2 A}.
\]
This decreases with $A$. Using $16/3$ and $4/3$ proves Eq.~\eqref{eq:gs-coefficient}. With dynamical links the integrated spectral weights near the selected energies thus agree with the predictions of three Weyl generations for each gauge factor.

\SupplementSection{Gauge anomaly cancellation and topological spectral flow}{sec:anomaly}

Reversing the chirality of the light fermions leaves their contribution to screening unchanged but reverses the predicted change in fermion number in a gauge cycle of unit topological charge. In a finite box an exactly conserved fermion number would require a compensating change outside the light sector~\cite{Banks91,GSn}. Pairing breaks fermion number while preserving fermion parity in each generation, allowing the predicted net gain of twelve light fermions in three generations.\footnote{For the decoupling problem in theories with heavy Yukawa fermions see Refs.~\cite{BD,GeorgiKaplanMorin}. For charge pumping with and without a mirror gap in a one-dimensional system see Ref.~\cite{ChiPump}.}

In dynamical $\mathrm{SU}(5)$ we prepare a gauge-invariant wave packet with energy of order $x^{-2}/L$, with $x$ setting the bare couplings (Sec.~\ref{sec:compact-b}). Up to an overall phase, the evolving state stays close in norm to a packet centered on a source-free classical cycle. We count particles minus holes in each multiplet and repeat the test with equally many zero crossings but zero topological charge. In Sec.~\ref{sec:anom-control} we also prescribe the links and traverse the cycle slowly enough to determine what happens to the rest of the sea.

On the finite sequence of Sec.~\ref{sec:scales} we measure space and time $t$ in units of $L$. The spatial coordinates $r_i$ have period one and $\mathcal H=LH$ generates evolution in $t$.

\subsection{Gauge anomaly cancellation and the fermion-number index}\label{sec:anomaly-a}

Gauge invariance is exact at finite spacing (Sec.~\ref{sec:compact-a}). For the light Weyl fields the cubic traces must cancel for local gauge invariance, while the quadratic traces determine fermion-number violation. If a traceless Hermitian generator $Z$ has fundamental eigenvalues $u_i$, those in $\mathbf{10}$ and $\overline{\mathbf5}$ are $u_i+u_j$ ($i<j$) and $-u_i$, respectively. Thus $\sum_i u_i=0$ gives
\begin{align}
 \operatorname{tr}_{10} Z^3&=(5-4)\sum_i u_i^3,
 &\operatorname{tr}_{\bar5}Z^3&=-\sum_i u_i^3,\\
 \operatorname{tr}_{10} Z^2&=3\sum_i u_i^2,
 &\operatorname{tr}_{\bar5}Z^2&=\sum_i u_i^2 .
 \label{eq:anom-traces}
\end{align}
The cubic traces cancel for every $Z$. Taking the mixed coefficient of three generators gives the vanishing symmetrized trace required for local gauge anomaly cancellation~\cite{GG72}. Each linear trace vanishes, excluding a mixed gauge--gravitational anomaly.

A loop of four-dimensional gauge backgrounds closing up to gauge equivalence tests the global anomaly on the five-manifold obtained by gluing its ends. Every closed spin five-manifold with an $\mathrm{SU}(5)$ bundle bounds a spin six-manifold to which the bundle extends~\cite{GEM}. The fermion phase is therefore fixed by the local anomaly and equals unity~\cite{WY,DGL}.

For the global fermion-number current one vertex of the triangle is the identity in each multiplet~\cite{Adler,BellJackiw}. The quadratic traces thus enter with the same sign and in the ratio $3:1$.

We use $\nabla_A=d+iA$ with $A$ Hermitian, $F=dA+iA\wedge A$, orientation $t123$ and left-handed Hamiltonian $D=-\boldsymbol\sigma\cdot\boldsymbol\pi$ with $\pi_i=-i\partial_i+A_i$. Relative to the filled negative levels, $N_{10},N_{\bar5}$ count particles minus holes. On a flat spacetime torus, for a cycle with no endpoint zero modes, the index counts upward minus downward crossings~\cite{AS3,APS3}. For topological charge $\nu$ this gives per generation
\begin{equation}
 \nu=\frac{1}{8\pi^2}\int\operatorname{tr}_5 F\wedge F,
 \qquad (\Delta N_{10},\Delta N_{\bar5})=(3,1)\nu .
 \label{eq:anom-index}
\end{equation}
Equivalently, $\mathrm{SU}(2)$ acting on two colors sees three doublets in the $\mathbf{10}$ and one in the $\overline{\mathbf5}$. The index preserves $N_{10}-3N_{\bar5}$, generation differences in each number and fermion parity per generation. At $\nu=1$ the three-generation vertex has twelve fermion legs~\cite{thooft}.

\paragraph{The auxiliary singlet and discrete anomalies.}
We ask whether the combination $N_{10}-3N_{\bar5}$ extends to a microscopic symmetry. Consider $U(1)_\chi$ rotations by $\alpha$ with charges $1,-3$ on $\mathbf{10},\overline{\mathbf5}$. The mixed $\mathrm{SU}(5)^2 U(1)_\chi$ anomaly vanishes by Eq.~\eqref{eq:anom-traces}, but the light fields give $\operatorname{tr}\chi=-5$ and $\operatorname{tr}\chi^3=-125$ per generation. A Weyl singlet of charge five would cancel both traces. Assigning this charge to the auxiliary singlets and $-2$ to the pairing field $X$ makes all three $\mathrm R'$ pairings neutral. The $\mathrm L'$ singlet Majorana pair carries charge ten and survives the average of Sec.~\ref{sec:matter-e}.

At $\alpha=\pi/2$ all fifteen light Weyl fermions acquire the phase $i$ but the Majorana term changes sign. It explicitly breaks this realization of the internal $\mathbb Z_4$ associated with the mod-16 anomaly~\cite{GEM}. The allowed angles obey $10\alpha=0\bmod 2\pi$. On these fields $\alpha=\pi/5$ acts as fermion parity times the inverse of the $\mathrm{SU}(5)$ center generator $e^{2\pi i/5}\mathbf1$.

\subsection{Four upward crossings per generation}\label{sec:anomaly-b}

To see which states carry the anomalous fermion number, we follow the evolution of the Dirac sea~\cite{Christ80,AGP}. We choose commuting magnetic and electric fields so that we can follow each crossing explicitly~\cite{NN83}. The magnetic field isolates a chiral Landau level and the electric field shifts its longitudinal momentum. With $P_i$ projecting onto fundamental color $i$, choose magnetic and electric generators $m=P_4-P_5$, $h_{\rm el}=P_4-P_1$. The flat connection $a_0=P_2-P_3$ distinguishes the three colors neutral under $m$ in a winding Wilson loop (Sec.~\ref{sec:anom-control}). In temporal gauge take the spatial potential for $0\le t\le T$ to be
\begin{equation}
 A=(a_0,2\pi m r_1,2\pi h_{\rm el} t/T),\quad T=10 .
 \label{eq:anom-cycle}
\end{equation}
The transition across $r_1=1$ is $\exp(-2\pi i m r_2)$. The lattice links $V(t)$ are $\exp(iA_i/n)$ with this factor on links crossing the seam. The gauge transformation $k=\exp(-2\pi i h_{\rm el} r_3)$ takes $V(0)$ to $V(T)$. The fluxes $F_{12}=2\pi m$ and $F_{t3}=2\pi h_{\rm el}/T$ give $\nu=\operatorname{tr}_5(mh_{\rm el})=1$.

These links solve the source-free classical lattice equations. The electric field is constant and divergence free, and opposite magnetic forces cancel since the uniform plaquettes commute with the transports.

For each weight $w$ write $b=w(m)$ and $q=w(h_{\rm el})$ for the magnetic and electric eigenvalues, each $0$ or $\pm1$. At longitudinal momentum $p_3$ (an odd multiple of $\pi$), $D(t)=D_\perp-\sigma_3(p_3+2\pi qt/T)$ with $D_\perp=-\sigma_1\pi_1-\sigma_2\pi_2$. For each eigenvalue $d>0$ of $D_\perp$ choose an orthonormal eigenbasis. Since $\{\sigma_3,D_\perp\}=0$, each basis vector $v$ and its partner $\sigma_3v$ span an invariant paired block with energies $\pm\sqrt{d^2+(p_3+2\pi qt/T)^2}$. Only a transverse zero mode can cross. For $b=0$, $d=|(p_1+w(a_0),p_2)|>0$ by antiperiodicity.

For $|b|=1$ we find the Landau levels by expanding along direction 2 in waves of momentum $\pi(2j+1)$, $j\in\mathbb Z$. The magnetic transition and antiperiodicity give $f_j(r_1+1)=-f_{j+b}(r_1)$ for the Fourier coefficients. We unfold them into one spinor on the line by setting $f_0(r_1+l)=(-1)^l f_{lb}(r_1)$ for integer $l$ and $0\le r_1<1$. Then
\begin{align}
 D_\perp^2={}&(-i\partial_1+w(a_0))^2
       +(2\pi b r_1+\pi)^2+2\pi b\sigma_3 .
\end{align}
For $d=\sqrt{4\pi l}$, $l=1,2,\ldots$, $D_\perp$ has one pair $\pm d$. For $\sigma_3=-b$ the spin term cancels the oscillator zero-point energy. This leaves one unpaired orbital proportional to $\exp[-\pi(r_1+1/(2b))^2-iw(a_0)r_1]$ with energy
\begin{equation}
 E=b(p_3+2\pi q t/T).
 \label{eq:anom-ladder}
\end{equation}
This orbital evolves only by a phase, even at $E=0$. For $b=q=\pm1$ the filled level at $p_3=-\pi b$ rises from $-\pi$ to $\pi$, giving one particle relative to the final sea~\cite{NN83}. Writing $ij$ for an antisymmetric component and $\bar i$ for a conjugate fundamental, we find $(b,q)=(1,1)$ for $24,34$ and $(-1,-1)$ for $15,\bar4$. All other weights have $bq=0$.

The four crossings per generation are all upward. Their weights sum to zero on traceless diagonal generators, so they carry no net diagonal gauge charge.

Starting from the filled sea, each paired block retains exactly one fermion. If the fermion ends at positive energy, the hole left at negative energy cancels its contribution to fermion number in that multiplet. No adiabatic approximation is needed.

\subsection{Evolution of the lattice fermions through the crossings}\label{sec:anomaly-c}

To transfer these counts to the lattice we first hold the links at $V(t)$. Only the kinetic and mixing terms of Eq.~\eqref{eq:mat-hop} contain $\mathrm L$. Thus the commutator with an $\mathrm L$ creator is linear even in the interacting theory. Bounding the two hopping errors suffices for any state of the other matter.

\paragraph{Sampling the Weyl orbitals.}
To measure occupations we need orthonormal lattice orbitals. The crossing levels all fit in $|E|<4$ in box units [Sec.~\ref{sec:anom-control}]. We construct larger lists of orbitals to control a range of energy cuts simultaneously. Sample Weyl spinors by $(S_{\rm lat}\phi)_j=n^{-3/2}\phi(j/n)$. At each endpoint we orthonormalize on $|D|\le0.036n$, using the same polar factor
$W_t=S_{\rm lat}(S_{\rm lat}^\dagger S_{\rm lat})^{-1/2}$ for all smaller cuts. We specify all occupations on this list at $t=0$ and measure through $0.030n$ at $t=T$, leaving room for the shift of at most $2\pi$.

For unit vectors with $|D(t)|\le0.037n$ and their covariant translates by up to half a period, $j\le n$ covariant derivatives along an axis give norm at most $(0.04n)^j$. A transverse derivative raises the oscillator index by at most one and translation shifts momentum by at most $\pi$. Including spin gives $\sqrt{(0.037n)^2+4\pi n+2\pi}+\pi<0.04n$ per derivative.
For $b=0$ the momenta commute. Inner-product densities are periodic since transition and fermion signs cancel. Only nonzero frequencies in $2\pi n\mathbb Z^3$ contribute to the sampling error. Integrating by parts $n$ times along the largest component $2\pi nr$ cancels the potentials in the product rule. Summing the $24r^2+2$ frequencies per shell bounds the error by
\[
 \sum_{r\ge1}(24r^2+2)\left(\frac{0.08}{2\pi r}\right)^n
 \le\eta_{\rm s}=40(0.013)^n .
\]
Thus $\|S_{\rm lat}^\dagger S_{\rm lat}-1\|\le\eta_{\rm s}$ on the endpoint spaces and $\|W_t-S_{\rm lat}\|\le2\eta_{\rm s}$.

\paragraph{Time evolution of a creation operator.}
Since $A_i$ is constant along axis $i$ and the transition and fermion signs match in both orientations, each straight hop implements a covariant translation,
$\mathsf T_i^l S_{\rm lat}=S_{\rm lat}\exp(i l\pi_i/n)$.
The kinetic and mixing terms thus act by $F_{\rm kin}$ and $d_1$ at $\pi_i/n$, followed by sampling and a factor $n$ for box units. For $|z|\le0.1$ both $F_{\rm kin}(z)-z$ and $d_1(z)$ are bounded by $e^{-M}<n^{-400}$ (Sec.~\ref{sec:matter-b}). Elsewhere each error is at most $2|z|$ by the derivative bounds and vanishing at zero. Thus $|\pi_i|>0.1n$ contributes at most $0.2(0.4)^n$ in norm by the $n$th derivative estimate. Summing the six errors gives at most
$6n[n^{-400}+0.2(0.4)^n]$ before sampling. Sampling adds at most $30n^2\sqrt{\eta_{\rm s}}$. The squared norm involves inner products of translates and the Weyl image, with at most $2M+1\le n$ coefficients of magnitude $\le\pi$ per symbol.

Let $c^\dagger(f)$ create an $\mathrm L$ fermion in orbital $f$ and $U_{\rm m}(t)$ denote evolution under $nH_{\rm m}[V(t)]=n\sum_A\mathcal D_A[V(t)]$. Solve $i\dot\phi=D(t)\phi$ backwards from a unit orbital with $|D(T)|\le0.030n$. Invariance of the blocks and the $2\pi$ bound keep $\phi$ within $0.031n$. Differentiating $U_{\rm m}^\dagger c^\dagger(S_{\rm lat}\phi)U_{\rm m}$ cancels the Weyl term. Since a creator has the norm of its orbital, integrating the error through $T=10$ and adding $4\eta_{\rm s}$ for the polar corrections gives
\begin{equation}
 \big\| U_{\rm m}(T)^\dagger c^\dagger(W_T\phi(T))U_{\rm m}(T)
       - c^\dagger(W_0\phi(0))\big\| < n^{-290}.
 \label{eq:anom-transfer}
\end{equation}
This operator bound requires no gap at a crossing.

\paragraph{Preparing a neutral sea.}
At $V(0)$ Gauss's law requires invariance under rotations fixing the links. These form the constant diagonal torus, since the loop winding along direction 1 at $r_2=1/4$ has distinct eigenvalues and transport fixes the rotation elsewhere. We use the same initial matter state for both cycles and both groups. In each generation $A$ fill just the negative levels on the initial list. This determinant $s$ acquires a torus phase since sampling preserves weights. On the remaining matter choose a lowest eigenvector of $\langle s|\mathcal D_A[V(0)]|s\rangle$ with active registers, inverse torus phase and even total parity including $s$.

This sector is nonempty. Of the $r_w$ listed orbitals of weight $w$, half are filled by symmetry of the initial ladders. Let $k_*$ be the least even integer $\ge\max_w r_w/2$. Since $r_w\le2n^3$ and $n$ is even, $k_*\le n^3$. For example, fill $k_*-r_w/2\le2n^3-r_w$ extra $\mathrm L$ orbitals per weight, leaving other modes empty and registers constant. The fifteen weights sum to zero on traceless generators. Thus neutrality and even parity are compatible. The product $v(0)$ of the three prepared states and $v(t)=U_{\rm m}(t)v(0)$ are torus invariant. We need no assumption about the absolute magnetic ground state.

\subsection{Preparing a physical state of the dynamical gauge field}\label{sec:anomaly-d}

The physical test requires the gauge field to follow the cycle under its own dynamics. In particular, spreading in a direction of negative magnetic curvature could invalidate the use of the classical links. At small $x$ we can evolve gauge fluctuations about $V(t)$ separately from $v(t)$ and bound the error, including matter backreaction, in physical norm. The index $\nu$ labels the smooth trajectory. Fluctuating links have no topological restriction. The estimates cover both cycles and both gauge groups.

\paragraph{Coordinates near the classical orbit.}
To impose Gauss's law we specify the packet transverse to gauge orbits and extend it by Eq.~\eqref{eq:compact-gauss}. Multiply each factor's metric of Sec.~\ref{sec:compact-a} by $\beta_f=x^2/e_f$, with $14<\beta_f<50$. The electric energy is then $-nx^2\Delta/2$ for the resulting Laplacian $\Delta$. In anti-Hermitian coordinates write the rescaled velocity as $E_0=\dot V V^{-1}/n$. For a site Lie algebra field $\eta$ and link $i\leftarrow j$ define the covariant difference and average
\[
 D_V\eta=\eta_i-\operatorname{Ad}_V\eta_j,\qquad
 A_+\eta=(\eta_i+\operatorname{Ad}_V\eta_j)/2 .
\]
Here $\operatorname{Ad}_V\eta_j=V\eta_j V^{-1}$. Infinitesimal gauge rotations span $\operatorname{im}D_V$. The constant diagonal fields form $\ker D_V$. We restrict site fields to its orthogonal complement.

A transverse slice requires control of the remaining singular values. Label each off-diagonal component by its root $\alpha$, the difference of two diagonal entries. For $\alpha(m)\ne0$ telescope transported differences around squares of side $n/2$ in the 12 plane. The phase $e^{i\pi\alpha(m)/2}$ differs from one by at least one in modulus, while the sum over edges costs at most $2n\|D_V\eta\|$ in norm over base points. For other roots use $e^{i\alpha(a_0)}$ around direction 1. Diagonal fields of zero mean obey the Fourier bound. Thus every nonzero singular value of $D_V$ is at least $1/(10n)$.

Take $U=\exp(x\Xi)V$ with $D_V^\dagger\Xi=0$ and $\max_\ell|\Xi_\ell|<2u$, $u=1000$. The orbit derivative in link logarithms is within $10^6xu$ of $D_V$, giving local inversion modulo the torus. For uniqueness suppose $g$ relates slice points $\Xi,\Xi'$. Each color pair has reference eigenvalues separated by at least $1/2$ on one of the same loops. Telescoping bounds off-diagonal entries of $g$ at one site by $100nxu$. Transport over at most $3n$ links puts $g$ near a single constant torus element. Removing the closest such element leaves $g=e^\eta$ with $\eta$ orthogonal to constant diagonal fields and $\|\eta\|_\infty\le10^{10}n^{5/2}xu$, allowing $n^{3/2}$ for the product distance. Then $x(\Xi'-\Xi)$ equals $D_V\eta$ up to $10^6(\|\eta\|_\infty\|D_V\eta\|+xu\|\eta\|)$. This follows from the exponential and logarithm series below $.01$, since at $\Xi=0$ nonlinear terms vanish for equal transported endpoint generators. The error is below $.01\|D_V\eta\|$, so projection onto $\operatorname{im}D_V$ forces $\eta=0$.

With volume Jacobian $\mathcal J$ and transverse Gaussian profile $\psi_0$, the initial packet on the slice is proportional to
\begin{equation}
 \mathcal J^{-1/2}\chi_u(\Xi)\exp(i\langle E_0,\Xi\rangle/x)
        \psi_0(\Xi)\,v(0).
 \label{eq:anom-packet}
\end{equation}
The Jacobian factor gives flat measure and the phase supplies the classical velocity. The cutoff $\chi_u$ is a product of smooth radial factors, one through $|\Xi_\ell|=u$ and zero beyond $1.5u$, with derivatives through second order bounded by $10^6$. Torus invariance of $\psi_0$ and $v(0)$ allows gauge-equivariant extension and normalization. At $t$ we center the trial packet at $V(t)$, replace $v(0)$ by $v(t)$ and evolve $\psi_0$ to $\psi_t$ with the quadratic Hamiltonian derived below.

\paragraph{Evolution of the transverse fluctuations.}
As the transverse subspace moves we transport an orthonormal frame by $\Pi_\perp(\dot \Xi-n[E_0,\Xi]/2)=0$, with $\Pi_\perp$ projecting onto $\ker D_V^\dagger$. Writing
\[
 \mathcal L \Xi=-D_V(D_V^\dagger D_V)^{-1}A_+^\dagger[\Xi,E_0],
\]
we obtain $\dot \Xi-n[E_0,\Xi]/2=-n\mathcal L \Xi$ by differentiating $D_V^\dagger \Xi=0$ and using $\dot D_V=-n\operatorname{ad}_{E_0}(A_+-D_V/2)$, where $\operatorname{ad}_X Y=[X,Y]$. Thus $\langle E_0,\Xi\rangle$ stays constant in this frame since $D_V^\dagger E_0=0$. Let $\Delta_\Xi$ be the flat transverse Laplacian. The magnetic energy is stationary at $V$, so after removing a scalar it starts with a quadratic term $B_2$ in $\Xi$. To order $x^0$ the fluctuations evolve under
\begin{align}
 H_2={}&\frac n2\left(-\Delta_\Xi+\tfrac14\|[\Xi,E_0]\|^2
               +3\|\mathcal L \Xi\|^2\right)+B_2 .
 \label{eq:anom-osc}
\end{align}
The velocity terms come from the link metric and the longitudinal momentum fixed by Gauss's law. Put $z=x\,\operatorname{ad}_\Xi$ and $j=(z/2)\coth(z/2)$. Differentiating the exponential gives inverse metric $G=j^2-z^2/4$ and orbit derivative $\mathcal O_V=jD_V-zA_+$. After extracting the phase and Jacobian in Eq.~\eqref{eq:anom-packet}, denote $-ix$ times the full gradient in link logarithms by $P+E_0/x$. Its transverse projection and Gauss's law give
\[
 \begin{aligned}
 P_\perp=\Pi_\perp P&=-i\nabla_\Xi+\tfrac i2\nabla_\Xi\log\mathcal J,\\
 \mathcal O_V^\dagger(P+E_0/x)&=x\,\mathsf Q_{\rm m},
 \end{aligned}
\]
where $\mathsf Q_{\rm m}$ is the matter charge projected off constant diagonal generators. Passing to the moving frame subtracts the real pairing of the logarithmic slice velocity $n(j E_0-x\mathcal L \Xi)$ with $(P+E_0/x)/x$. The coordinate change is isometric and the real density derivative drops out of the Hermitian part. Subtracting the scalar $-n\|E_0\|^2/(2x^2)$ leaves the kinetic form, in units of $n/2$,
\[
\begin{aligned}
 &P^\dagger GP+2\operatorname{Re}\langle\mathcal L \Xi+(G-j)E_0/x,P\rangle\\
 &\hspace{8pt}+\tfrac14\|[\Xi,E_0]\|^2+\|(j-1)E_0/x\|^2 .
\end{aligned}
\]
Since $j=1+O(x^2)$ and $z^\dagger=-z$, Gauss's law gives $D_V^\dagger P=-A_+^\dagger[\Xi,E_0]+O(x)$. Thus to leading order $P-P_\perp=\mathcal L\Xi$ and $P_\perp=-i\nabla_\Xi$. The longitudinal square and cross term give the factor three in Eq.~\eqref{eq:anom-osc}.

\paragraph{Gaussian profile.}
To set the initial widths we diagonalize Eq.~\eqref{eq:anom-osc} at $t=0$. For each normal coordinate $y$ with Hamiltonian $np^2/2+\lambda y^2/(2n)$, $p=-i\partial_y$, take a centered Gaussian with variances $n/(2\omega)$ and $\omega/(2n)$ in position and momentum. Choosing $\omega=\sqrt{\max(1,\lambda)}$ keeps unstable modes normalizable without altering their evolution.

The initial product Gaussian $\psi_0$ is torus invariant since widths depend only on $\lambda$. The frame and quadratic evolution preserve this invariance.

\paragraph{Width of the propagated packet.}
Even for negative stiffness $\lambda$, which allows exponential growth, we need a narrow packet on each link through $T=10$. We first bound the growth of the unstable modes and then show that they have little weight on any one link. Write $B_2=\langle\Xi,K_B\Xi\rangle/(2n)$ before transverse restriction. Adding a divergence term that vanishes on the slice, we compare $K_B$ to $L_V=1+n^2D_V^\dagger D_V$ acting on each link component, now retaining the kernel. We need $K_B\ge-39$ and $\|K_B+n^2D_VD_V^\dagger-L_V\|\le10^6$.

For either group $x^2V_G(U)=\|\mathcal W(\mathcal R(U)-1)\|^2/2$ in normalized Hilbert--Schmidt norm. Here $\mathcal R$ is the fundamental or the representation of Sec.~\ref{sec:sm-a}, and $\mathcal W$ weights orthogonal components by $\sqrt{\beta_f}<8$. Thus $\|\mathcal W d\mathcal R(Z)\|=|Z|$ and $\|d\mathcal R(Z)\|_{\rm op}\le\sqrt{6/14}\,|Z|$.

At a planar plaquette $e^B$, $B=2\pi i m/n^2$, the left gradient $G_p$ of $x^2V_G$ satisfies $|G_p-B|\le10^5/n^4$. Indeed $\|d\mathcal R(B)\|_{\rm op}\le7/n^2$, so linearizing the weighted displacement and its derivative costs $8(7/n^2)^2$ and $56|Z|/n^2$. The geodesic Hessian is positive since the squared first derivative gives at least $(1-56/n^2)^2|Z|^2$ and the remaining term at most $448|Z|^2/n^2$ in magnitude. Transporting the four oriented link velocities $Z_i$ to one corner gives $\prod_i\exp(sZ_i)e^B$. The additional second variation
$\sum_{i<j}\langle[G_p,Z_i],Z_j\rangle$ is bounded by $3\cdot13\sum_i|Z_i|^2/(2n^2)$ since $\|\operatorname{ad}_B\|\le4\pi/n^2$. Each horizontal edge enters two planar plaquettes, the others being flat, giving $-39$. The same estimates bound the difference from the covariant curl square by $2\cdot10^4(\sum_i|Z_i|)^2/n^2$ before rescaling, including the final plaquette factor in the curl. Summing gives a factor 16. Commuting shifts to combine curl and divergence adds at most $14/n^2$ per commutator.

To track the normal modes, fix a root $\alpha$ (zero for diagonal fields) and integer Fourier label $k_3$ along direction 3. Rotating the third polarization back through half the link angle gives $nD_{V,3}=s$ up to a fixed phase, $s=2n\sin[\pi(k_3+\alpha(h_{\rm el})t/T)/n]$. The mixed plaquettes are flat. The augmented stiffness is therefore the planar stiffness plus $s^2$ on in-plane modes and $n^2D_{V,12}^\dagger D_{V,12}+s^2$ on the third polarization, with $D_{V,12}$ the planar differences. By stationarity the planar magnetic Hessian annihilates planar gradients. The in-plane transverse modes are fixed and their stiffnesses vary by $s^2$.

A normalized planar gradient with singular value $d>0$ of $nD_{V,12}$ and the corresponding third polarization both have stiffness $d^2+s^2$. In this plane $(-s,d)/\sqrt{d^2+s^2}$ is transverse. Its derivative is longitudinal, so it obeys the frame rule. Constant diagonal zero modes are stationary. The loop estimates give $d\ge1/2$. In the rotating direction the velocity terms add
\[
 \left(\frac{\pi\alpha(h_{\rm el})}{nT}\right)^2\frac{d^2}{d^2+s^2}
     +3\left(\frac{d\dot s}{d^2+s^2}\right)^2
\]
to the stiffness.

To bound growth set $\varpi=\sqrt{\lambda+80}$ for each instantaneous stiffness $\lambda$, including unstable modes. Since $|\alpha(h_{\rm el})|\le2$, we have $|\dot s|\le1.26$, $|\ddot s|\le1/n$, and $|d\dot s/(d^2+s^2)|\le2.52$ with derivative bounded by 7. Thus $|\dot\lambda|\le2.52\varpi$ on planar transverse modes and $\le2.52\varpi+158$ on rotating modes. In coordinates $(\sqrt{\varpi/n}\,y,\sqrt{n/\varpi}\,p)$ the symmetric part of the generator has norm at most
$40/\varpi+|\dot\lambda|/(4\varpi^2)<6.5$
using $\varpi\ge\sqrt{41},\sqrt{80}$ respectively. Initially $1\le \varpi/\omega\le9$, so the scaled covariance grows by at most $e^{2(6.5)T}$ and stays below $10e^{130}$. With $\varpi\le11n$ the standard deviations along unit position and momentum directions are at most $10^{33}\sqrt n$ and $10^{33}$.

The broad modes have little weight on any one link. Extend $\varpi^2$ to longitudinal modes by the augmented magnetic stiffness plus 80. Then $A_\varpi=\varpi^2+10^6\ge L_V$ and $\|A_\varpi-L_V\|\le2000101$. For a unit vector $\xi$ on one link the diagonal heat kernel of $L_V$ is bounded by the flat kernel since transport along each walk is isometric. Integrating against $1$ or $t$ gives
\[
 \langle\xi,L_V^{-j}\xi\rangle
 \le n^{-3}\sum_k (1+16|k|^2)^{-j}
 \le\begin{cases}n^{-2},&j=1,\\2n^{-3},&j=2.\end{cases}
\]
The centered momentum cube has at most $26r^2$ points per shell of maximum norm $r\ge1$. Let $\Pi_{\rm lo}$ project onto $\varpi\le10^4$ at the observation time. Since $A_\varpi^{-1}=[1-A_\varpi^{-1}(A_\varpi-L_V)]L_V^{-1}$ and $A_\varpi\ge10^6$, $\|\Pi_{\rm lo}\xi\|\le4(1.01\cdot10^8)\|L_V^{-1}\xi\|$. With $j=2$ these modes contribute variance at most $10e^{130}\,32(1.01\cdot10^8)^2/n^2<10^{-15}$.

Since $|\dot \varpi|<14$, the other modes stayed above $\varpi=9800$. The symmetric part of their generator has norm below $.005$, so the scaled covariance is at most $1.01e^{.1}/2<.57$. Modes evolve independently and
$(1-\Pi_{\rm lo})\varpi^{-1}\le1.01A_\varpi^{-1/2}\le1.01L_V^{-1/2}$.
Cauchy--Schwarz and the $j=1$ bound give single-link variance below $.58$ in each unit direction. Taking the Gaussian exponential moment of $.8|\Xi_\ell|^2$ in at most 24 dimensions and summing over links gives $\Pr(\max_\ell|\Xi_\ell|\ge u) \le 3\cdot14^{12}n^3 e^{-.8u^2}<n^{-200}.$

\paragraph{Error of the packet approximation.}
We bound the trial packet's residual in the full Schr\"odinger equation. Site charges can reach the angular cutoff $q_b=10^{124}$. We therefore separate the term linear in both charge and $x$ before estimating the remainder. Throughout $10^{45.22}<n<10^{48.24}$ and $x=(25/13)10^{-424}$.

Gauss's law and the separation of transverse and orbit coordinates give
\[
 \begin{aligned}
 P&=P_\perp+\mathcal F\big[x\mathsf Q_{\rm m}
   -(\mathcal O_V-D_V)^\dagger(E_0/x+P_\perp)\big],\\
 \mathcal F&=(\mathcal O_V^\dagger|_{\operatorname{im}D_V})^{-1},\\
 \mathcal J&\propto(\det G)^{-1/2}
       |\det(\mathcal O_V^\dagger|_{\operatorname{im}D_V})| .
 \end{aligned}
\]
The register degrees and fermion representations give $\|\mathsf Q_{\rm m}\|\le10^5 q_b n^{3/2}$. To separate orders by Cauchy's estimate, replace $x$ in the kinetic form by $\zeta$ at fixed metric, background and state, and multiply the charge by $\tau$. Take adjoints on the real axes before analytic continuation with fixed determinant sign. The poles at zero are removable.

For $|\zeta|\le r_0=10^{-14}/n$, $|\tau|\le 10^{-86}$, the series give $\|j-1\|,\|G-1\|\le10^5|\zeta|^2u^2$ and $\|\mathcal O_V-D_V\|\le10^6|\zeta|u$, hence $\|\mathcal F\|\le20n$. First and second derivatives of $\mathcal O_V,G$ along unit directions have Hilbert--Schmidt norm below $10^8|\zeta|$ since each direction inserts a block diagonal bracket of norm below 100 in this metric. Differentiating $\mathcal F$ gives a bound $10^{12}n^2|\zeta|$. The first two derivatives of $\log\mathcal J$ are bounded by $10^{30}n^{5/2}|\zeta|$ using trace pairing with the inverse of Hilbert--Schmidt norm below $200n^{5/2}$. The term with two first derivatives and inverses contributes at most $10^{22}n^2|\zeta|^2$.

We estimate the kinetic operator in Sobolev orders zero through two on the slice, with Fourier weight $(1+|\xi|^2/h_S^2)^{1/2}$ per order, $h_S=10^{36}n^{3/2}$. Gradient and divergence cost $h_S$ per order lost. A multiplier bounded together with each unit derivative by $C$ has norm at most $2C$ through order one since $\sqrt{72n^3}<h_S$. Using $\|E_0\|\le10^4/\sqrt n$, $\|\mathcal L\|\le10^6/n$ and $\|\Xi\|\le20u n^{3/2}$ gives, including one derivative,
\[
 \begin{aligned}
 \|\zeta\mathcal F\tau\mathsf Q_{\rm m}\|&\le10^{31}n^{3/2},\\
 \|\mathcal F(\mathcal O_V-D_V)^\dagger\|&\le .001,\\
 \|\mathcal F(\mathcal O_V-D_V)^\dagger E_0/\zeta\|&\le10^{16}\sqrt n,\\
 \|\mathcal L\Xi\|+\|(G-j)E_0/\zeta\|&\le10^{18}\sqrt n .
 \end{aligned}
\]
The last bound covers $[\Xi,E_0]$ and $(j-1)E_0/\zeta$ too. Applying the multiplier estimate before taking the divergence gives a bound of $100h_S$ each for $P$ from order two to one and $P^\dagger$ from order one to zero. Thus the scalar-subtracted kinetic operator is bounded by $10^7 n h_S^2$ from order two to zero.

The cut Gaussian has order-two norm below 10. The uncut momentum covariance has trace below $72\cdot10^{66}n^3$ and the fourth moment is at most three times the squared trace. Cutoff derivatives through second order cost $10^{20}n^6$ and require a link in the tail. In the commutator with $H_2$ at most one derivative hits the Gaussian, whose logarithmic derivative is linear in $\Xi$. The same moment bound and $\|\dot\Xi\|\le10^7\|\Xi\|$ bound this commutator and the cutoff time derivative by $10^{100}n^{30}$ in fourth mean relative to the Gaussian. H\"older's inequality with the fourth root of the tail probability reduces this to $n^{-10}$ in norm, including normalization.

At $\tau=0$ Cauchy's estimate bounds the positive powers of $\zeta$ by $20\cdot10^7 n h_S^2 x/r_0\le10^{95}xn^5$. For charge terms of degree at least two in $\zeta$, evaluation at $\tau=1$ costs a factor $3\cdot10^{172}$ since the dependence on $\tau$ is quadratic. This adds at most
$60\cdot10^{172}\cdot10^7 n h_S^2(x/r_0)^2<10^{318}x^2n^6$.
The linear charge term is the Hermitian part of $2nx\langle\mathcal L\Xi,\mathcal F(0)\mathsf Q_{\rm m}\rangle$, half each from the longitudinal square and moving slice. On the cutoff support $\|\mathcal L\Xi\|\le 2\cdot10^{10}\sqrt n$. With $\|\mathcal F(0)\|\le20n$ and the charge bound above this costs at most $10^{141}xn^4$.

For the magnetic remainder the trace formula bounds the third derivative of $x^2V_G$ by $10^{14}(8u)^3$ per plaquette, giving total error below $10^{35}xn^4$.

For the matter error a first derivative bound uniform in the links suffices. Fix the active or inactive status of each register, preserved by site rotations. Equations~\eqref{eq:mat-strength} and~\eqref{eq:prop-halo} bound the strength per center by $6\cdot236001\delta$ through radius $h_a=1037000010$ with remainder below $10^{-310}$ through $r_H$. Within radius $b$ each center uses at most $J(b)=3b(2b+1)^3$ path steps for one ordering. The same bound applies per link after summing centers, since each offset and step fixes the center. Each insertion costs at most $100q_b$ by the degree bound. Allowing inverse paths and averaging the orders, the norm of a unit link derivative in lattice units divided by $q_b$ is bounded by
\[
\begin{aligned}
 &10^6[6\cdot236001\delta\,J(h_a)+10^{-310}J(r_H)]\\
 &\qquad +10^{60}/q_b<10^7.
\end{aligned}
\]
The last term covers straight hops since Parseval on the symbol derivative and Cauchy--Schwarz bound the first absolute moment per symbol by $\sqrt{2M+1}$. Integrating along $\exp(sx\Xi)V$, $0\le s\le1$, and summing over links gives a box energy error below $3n^4(1.5ux)10^7q_b<10^{136}xn^4$.

Each residual is below $10^{-12}n^{-1.4}$ on the sequence. Unitarity bounds the norm error of the trial packet through $T=10$ by the integrated residual, below $10^{-4}n^{-1.4}$ up to a scalar phase.

Since $10^{-2}<n\|E_0\|^2<10^8$, the phase gradient dominates the remaining momentum of order $h_S$. With plaquette displacements of order $n^{-2}$ and matter norm below $10^{120}n^4$, the packet has energy of order $x^{-2}/L$ under the unrestricted Hamiltonian of Eq.~\eqref{eq:compact-H}.

\subsection{Net fermion number and a zero-index control}\label{sec:anom-control}

To distinguish the signed index from the total number of crossings, change only the electric generator in Eq.~\eqref{eq:anom-cycle} to $h_{\rm el}'=P_2-P_1$. With $V(0)$ unchanged we have
\[
 \operatorname{tr}_5((h_{\rm el}')^2)=\operatorname{tr}_5(h_{\rm el}^2)=2,\qquad
 \nu'=\operatorname{tr}_5(mh_{\rm el}')=0 .
\]
The $\mathrm{SU}(5)$ field magnitudes are unchanged, but the electric and magnetic fluxes are now orthogonal in color space.

With $q=w(h_{\rm el}')$, the level at $p_3=-\pi q$ in Eq.~\eqref{eq:anom-ladder} crosses upward for $bq=1$ and downward for $bq=-1$. In each generation the upward weights are $15,24$ and the downward weights $14,25$, all in the $\mathbf{10}$. The two particles and two holes have zero total gauge weight.

This source-free path closes by $k'=\exp(-2\pi i h_{\rm el}'r_3)$. We use the new velocity and corresponding Gaussian $\psi_0$ in Eq.~\eqref{eq:anom-packet}. The orbit bounds use only $m,a_0$ and the estimates hold since $|w(h_{\rm el}')|\le1$ and $|\alpha(h_{\rm el}')|\le2$.

\paragraph{Measuring the net change in each multiplet.}
We compare occupations in a common basis by closing with $k^{-1}$ or $(k')^{-1}$. This shifts longitudinal momentum by $2\pi q$, identifying the final orbitals and their polar orthonormalization with the initial ones. Subtract filled-sea occupations and sum by multiplet and generation.

Every retained paired block starts with one fermion since the initial list extends more than $2\pi$ beyond the final cut. An absolute-energy cut keeps or discards both levels together. We may therefore rotate within each block to the occupied and empty orbitals of the evolved Weyl state without changing any count. The paired blocks contribute zero and every unpaired crossing ends at $\pm\pi$. This gives $(3,1)$ per generation for the unit-index cycle and $(0,0)$ for the control.

The cut $|E|<4$ includes every crossing level and lies well below the mirror threshold. The paired levels have endpoint magnitude at least $\sqrt2\pi$ for $b=0$ or $\sqrt{4\pi+\pi^2}$ otherwise. This leaves just the levels at $\pm\pi$ for eight magnetically charged weights, or 48 orbitals in three generations. The counts hold jointly for all cuts from $4$ to $0.030n$, including $0.995n\gamma/2$ since $n_b\gamma>16.57$. The widest cut exceeds the mirror scale. None restricts total packet energy.

\paragraph{Gauge-invariant occupation projectors.}
With fluctuating links we must determine color from the gauge field itself. Wind once in direction 1 from $z=(0,1/4,0)$, available since $4$ divides $n$. At $V(0)$ the Wilson loop is $\exp[i(a_0-\pi m/2)]$ with eigenangles $0,\pm1,\pm\pi/2$, separated by chord distance greater than $0.5$. Match each eigenvalue within $0.1$ of its reference, counting a mismatch as failure, and order eigenvectors as columns of a frame of determinant one.

Transport the orbitals from each site to $z$ on the reference links, rotate by this frame and transport back on the actual links along the same fixed shortest axis paths. The common unitary preserves orthonormality. A gauge transformation rotates the resulting orbitals covariantly up to phases from the frame. Each orbital has definite weight, so the phases cancel in its occupation projector.

At either endpoint, after closing if necessary, links on the packet slice differ from their references by at most $d_*=4000x$ in fundamental operator norm. The loop thus changes by at most $nd_*<0.001$. The eigenvalue equation bounds the norm of the projection of each eigenvector off its reference line by $nd_* /(0.5-nd_*)$. Phase matching costs below $4nd_*$ per column, paths at most $3nd_*/2$ each way and exterior squares at most twice the unitary error. Thus each orbital changes by less than $100nd_*$ even in the rotated pairs.

For an ideally occupied orbital the squared norm after applying its creator is the vacancy probability. For an empty one we use its annihilator. Each norm on $v(t)$ with the transported orbitals at either endpoint is below $n^{-290}+100nd_*$ by Eq.~\eqref{eq:anom-transfer}. The occupation projectors commute. Summing squared errors over at most $2\cdot15\cdot3n^3$ modes bounds the norm of the component with any wrong count by
\[
 d_{\rm occ}=\sqrt{90n^3}\,(n^{-290}+100nd_*)<10^{-5}n^{-1.4}.
\]
This holds across the slice and hence in physical norm. Projecting onto initial success changes the unnormalized vector by at most $d_{\rm occ}$, preserved by unitarity. Adding the packet error gives per preparation
\begin{equation}
 \begin{aligned}
 \Pr(\text{any wrong count})
 &\le d_{\rm occ}^2+(2d_{\rm occ}+10^{-4}n^{-1.4})^2\\
 &<10^{-6}n^{-2.8}.
 \end{aligned}
 \label{eq:anom-failure}
\end{equation}
This covers all generations and cuts. Two cycles for each gauge group give four preparations per spacing. Summing over all eleven spacings bounds the probability of any failure by $4\times10^{-6}n_b^{-2.8}/(1-2^{-2.8})<1.2\times10^{-132}$.

\paragraph{Where did the fermions come from?}
The packet measurement leaves open whether the twelve particles produced in the unit-index cycle leave twelve holes in unobserved modes. On a larger torus we prescribe the same gauge cycle and slow it down. We show that the final state is close in norm to the original matter ground state with the twelve particles added.

This result also constrains exact on-site symmetries. Let $S$ be a product of even on-site matter unitaries commuting with every site gauge rotation and the unprojected matter Hamiltonian for all links. Suppose $S$ multiplies $\mathrm L$ creators in generation $A$ by phases $u_A,v_A$ on $\mathbf{10},\overline{\mathbf5}$, respectively, with arbitrary consistent action on the auxiliary system. We show that
\begin{equation}
 u_A^3 v_A=1\qquad (A=1,2,3).
 \label{eq:anom-phase}
\end{equation}
Thus continuous charges satisfy $3q_{10}+q_{\bar5}=0$ in each generation, excluding ordinary fermion number.

To make the flux a weak perturbation, extend $S$ periodically to side $n_*=n\lceil10^{10000}/n\rceil$. First check that the symmetry extends. At identity links the coefficients of $\mathrm L^\dagger$ in $SH_{\rm m}S^\dagger-H_{\rm m}$ vanish. The transformed $\mathrm R$ fields still anticommute with $\mathrm L$ and its adjoint. Mixing displacements are distinct since $2M<n$, giving independent odd operators at distinct sites. At least one mixing coefficient is nonzero. Hence $\mathrm R$ creators share the $\mathrm L$ phases and all straight hops remain invariant.

The remaining terms and paths fit in balls of radius $r_H$. Expand the difference in identity and traceless site matrices and constant and mean-zero link functions. Mark nonidentity sites and endpoints of nonconstant links. Relative to any mark the others and contributing centers lift uniquely since $4r_H<n$. Site parities commuting with $S$ move boundary signs out of each neighborhood. Each marked coefficient thus vanishes by the same cancellation on the original torus. The constant coefficient vanishes by the matrix trace.

\paragraph{A gapped complement on the auxiliary torus.}
To transport the unobserved modes we need a unique gapped ground state on the complement of a fixed light space. The light space must stay fixed even as its levels cross zero. Take all paired blocks and unpaired levels through $0.030n_*$ at the start of the unit-index cycle. Their continuum span is invariant, contains all levels through $0.024n_*$ and stays within $0.031n_*$ throughout. Use polar sampling on this fixed span and order its lattice Fock factor first. Define $H_{\rm c}(t)$ on the complement by taking the matrix element of the unjoined matter Hamiltonian in box units in the empty light state.

We temporarily gap the crossings by coupling to the reflected copy with the full momentum-dependent mass of Sec.~\ref{sec:matter-c}, whose maximum is $1/512$ in lattice units. For the stability estimate we need a periodic gauge with links close to the identity. In the weak $\mathrm{SU}(2)$ block we unwind the transition along quarter great circles from the identity through $i\sigma_1$ to $\exp(2\pi i m r_2)$ as $r_1$ runs from zero to one. Parametrize each half by the normalized integral of $[s(1-s)]^{100}$ on $[0,1]$. Its derivative is at most 201, giving a $C^{100}$ frame with every link within $10^{10}/n_*$ of the identity.

Add the change in physical matter terms to the protected identity-link Hamiltonian of Sec.~\ref{sec:matter-f}, keeping the join fixed. Telescoping transports costs at most $10^{10}/n_*$ per step times the site generator norm $<10^{130}$. There are at most $2J(r_H)$ steps per density including inverses, with strength $<10^{30}$. Straight hops cost $<10^{18}M^2/n_*$ by the coefficient bound $\pi$. The radius weight is below three, giving interaction norm $<10^{600}/n_*<10^{-6600}$ at $(1/2,10^{300})$. Equation~\eqref{eq:mat-small} gives a unique ground state with gap above $10^{-70}$ in lattice units. Removing the identity-link protection costs at most $10^6n_*^3e^{-M}<n_*^{-34}$.

Back in diagonal gauge restore the Weyl matrix on the light space and delete couplings to the complement in both copies. The reflected copy has opposite Weyl sign and the same error bound. Summing the hopping errors of Sec.~\ref{sec:anomaly-c} over columns and adjoints costs $<n_*^{-30}$ in box units.

It remains to project the join onto this light space. Undo the frame on each normalized join plane wave, $|p|\le3n_*/256$, obtaining a spinor $f$. Factoring out the wave replaces $D^2-|p|^2$ by $D^2+2p\cdot\boldsymbol\pi$. On each piece the frame extends analytically a distance $10^{-6}$ with norm below 100 by the integral formula. Shrinking this radius in 80 equal steps, Cauchy's estimate gives $\|(D^2-|p|^2)^{40}f\|\le100(10^9 n_*)^{40}$. The pieces match through order 100. For the component $g$ above $|D|=.024n_*$ the squared spectral separation exceeds $.0004n_*^2$, giving $\|(D^2+100)^2g\|<n_*^{-35}$. The oscillator or neutral plane waves bound each axial covariant derivative through fourth order by 16 times this norm. Four integrations by parts in $|g|^2$ as in Sec.~\ref{sec:anomaly-c} give $\|S_{\rm lat}g\|<2n_*^{-35}$. Projecting both legs thus costs $<n_*^{-29}$ in box units after summing modes.

These errors leave the gap open. The result is a tensor sum of joined light modes and two independent complements, so each complement has a unique ground state with gap exceeding $10^{-71}n_*$ in box units. At both endpoints the unjoined light gap is at least $\pi$, giving a gap of at least $\pi$ for the unjoined tensor sum. By the hopping estimate the true unjoined ground state is within $n_*^{-25}$ of the sea times the complementary ground state up to phase. Gauge covariance identifies the true ground lines under closing.

\paragraph{Slow evolution through the crossings.}
Write $N=n_*$ and traverse the path $V(Tu)$ of Eq.~\eqref{eq:anom-cycle}, $0\le u\le1$, in time $\tau=N^{18}$ in box units. The cycle must be slow enough for the paired levels and the complement to follow their ground states. It must also end before the small errors in the light hopping accumulate. Indeed, for the unjoined Hamiltonian $H(u)=NH_{\rm m}[V(Tu)]$ the hopping estimate above gives
\[
 \|H-K\|<N^{-30},\quad
 K(u)=d\Gamma(D(Tu))+H_{\rm c}(Tu),
\]
where $d\Gamma$ denotes second quantization on the fixed light space. Integrating this error bounds the norm difference of the two evolutions by $\tau N^{-30}$.

The unpaired orbitals are independent of $u$. We fix their occupations at the initial sea values in the comparison Hamiltonian $K$ only. Their energies now contribute only a scalar, even at a crossing. The remaining light levels stay away from zero since each paired block has $d\ge\pi$ by antiperiodicity or the Landau spectrum. Together with the complement gap this gives a unique ground state in this sector with gap greater than one throughout the cycle.

To bound the adiabatic error~\cite{Kato}, we need two derivatives of $K$. Both $\|K'\|$ and $\|K''\|$ are below $B=N^5$, with primes denoting $u$ derivatives. The one-particle light matrix depends linearly on $u$ with slope of norm at most $2\pi$ on at most $90N^3$ orbitals. The compression defining $H_{\rm c}$ is fixed. By the product rule each derivative costs a factor of at most $2J(r_H)10^{130}(2\pi/N)$ on a transported interaction and $2\pi M/N$ on a straight hop. With the strengths above these bounds suffice even after summing over $N^3$ sites and multiplying by $N$ for box units.

Choose the sector ground state $v$ of energy $E$ with $\langle v,v'\rangle=0$. Let $R$ invert $K-E$ on its orthogonal complement in this sector and vanish on $v$. Differentiating the eigenvalue and inverse equations gives $v'=-RK'v$, $\|R'\|\le4B$ and hence $\|(Rv')'\|\le10B^2$. The trial state
\[
 e^{-i\tau\int_0^u E(w)\,dw}\big(v+iRv'/\tau\big)
\]
has residual of norm at most $10B^2/\tau$ in $i\partial_u-\tau K$. Including both endpoint corrections costs at most $12B^2/\tau$ in norm.

By Eq.~\eqref{eq:anom-ladder} the state $v(1)$ is the terminal sea with four extra particles per generation and the complement in its ground state. Closing by $k^{-1}$ takes the four crossing orbitals of Sec.~\ref{sec:anomaly-b} to $p_3=\pi b$ in the initial frame, up to $4\eta_{\rm s}$ per orbital from polar sampling at side $N$. Let $\mathcal O_A^\dagger$ create these four particles in generation $A$. Write $\phi$ for the true initial ground state and $C(1)$ for the evolution under $H$ followed by closing. Comparing the seas with the true ground states at both ends gives, for some phase $\theta$,
\begin{align}
 &\left\|C(1)\phi-e^{i\theta}\prod_A\mathcal O_A^\dagger\phi\right\|\notag\\
 &\quad\le 12B^2/\tau+\tau N^{-30}+2N^{-25}+48\eta_{\rm s}
 \notag\\[-2pt]
 &\quad<13N^{-8}.
 \label{eq:anom-closed-state}
\end{align}
Thus no compensating holes are needed. The estimate uses the long duration and prescribed links. It leaves the final state of the unobserved modes in the dynamical packet undetermined.

\paragraph{The constraint in each generation.}
To isolate one generation, multiply the duration by a real parameter $s$ and close by $\exp(2\pi i s h_{\rm el}r_3)$. The resulting $C(s)$ commutes with $S$, is analytic in $s$ and satisfies $C(0)=1$. The unique ground state $\phi$ is an eigenvector of $S$. At prescribed links the unjoined Hamiltonian is a sum over independent generations, so both $\phi$ and $C(s)$ factorize over generations. The norm bound gives $|\langle\phi|\prod_A\mathcal O_A C(1)|\phi\rangle|>0.9$, so each generation has a nonzero amplitude with its insertion at $s=1$. In $\langle\phi|\mathcal O_A C(s)|\phi\rangle$ this factor multiplies two spectator amplitudes equal to one at $s=0$. None of the three analytic factors vanishes identically, so their product is nonzero for some real $s$. Conjugating by $S$ multiplies it by $(u_A^3v_A)^{-1}$ while leaving it unchanged, proving Eq.~\eqref{eq:anom-phase} even if $S$ mixes generations on the complement.

\SupplementSection{Gauging the Standard Model subgroup}{sec:sm}

Gauging only the Standard Model subgroup of $\mathrm{SU}(5)$ lets us distinguish quarks from leptons in a gauge-invariant measurement. The weaker singlet constraint increases the number of low-lying three-fermion states from 54 to 252 at the momentum of Sec.~\ref{sec:spin}. We can also resolve the spectral flow of Sec.~\ref{sec:anomaly} into changes in baryon and lepton number.

\subsection{One matter interaction, a different Gauss law}\label{sec:sm-a}

The matter Hamiltonians $\mathcal D_A[\rho U]$ of Eq.~\eqref{eq:mat-assembled} are $\mathrm{SU}(5)$ covariant. We can therefore keep all three unchanged while restricting the links and gauge transformations in Gauss's law~\eqref{eq:compact-gauss} to
\[
 G_{\rm SM}=S(U(3)\times U(2))
 \simeq[\mathrm{SU}(3)\times\mathrm{SU}(2)\times U(1)]/\mathbb Z_6 .
\]
Here $\rho$ is the inclusion in $\mathrm{SU}(5)$. For $U=\operatorname{diag}(U_{(3)},U_{(2)})$ choose $z^6=\det U_{(2)}$. Then $U_{(3)}=z^{-2}A_3$ and $U_{(2)}=z^3A_2$ with $A_j\in\mathrm{SU}(j)$. The $U(1)$ phase on a field of hypercharge $Y$ is $z^{6Y}$. The kernel of $(A_3,A_2,z)\mapsto U$ consists of $z^6=1$, $A_3=z^2\mathbf1_3$, $A_2=z^{-3}\mathbf1_2$~\cite{Tong}. A gauge cycle can thus close even when the three factors do not close separately.

All three gauge fields are dynamical. We work on the finite sequence of Sec.~\ref{sec:scales}, where the lower bound on the mirror threshold of Sec.~\ref{sec:patch} applies to the subgroup.

\paragraph{Electric and magnetic energies.}
To set independent couplings $g_{0f}$ for $f=Y,2,3$ directly on the quotient, measure plaquette displacements in the representation $\mathcal R(U)=U\oplus\det U_{(2)}$ with squared norm $\|Z\|^2=\operatorname{tr}(Z^\dagger Z)/6$. The last component has hypercharge one and enters only the gauge energy. With the simple generators normalized to trace square $1/2$, the squared lengths are $m_Y=(3/9+2/4+1)/6=11/36$ and $m_2=m_3=(1/2)/6=1/12$. Taking $e_f=m_f g_{0f}^2$ in Eq.~\eqref{eq:mat-full} gives
\begin{equation}
 aH_{\rm gauge}=-\tfrac12\sum_{\ell,f}e_f\Delta_{\ell f}
 +\sum_{p,f}V_f(U_p)/e_f .
 \label{eq:sm-gauge}
\end{equation}
To check positivity of the plaquette functions of Sec.~\ref{sec:compact-a}, let $\mathcal P_j$ project orthogonally onto the traceless part of block $j=2,3$ and set $\mathcal P_Y=1-\mathcal P_2-\mathcal P_3$. Then
\[
 V_f(U)=\tfrac12\|\mathcal P_f(\mathcal R(U)-1)\|^2\ge0.
\]
In particular the two traces and the determinant contribute
\[
 V_Y=\frac{1-\operatorname{Re}\det U_{(2)}}{6}
     +\sum_{j=2,3}\frac{|j-\operatorname{tr}U_{(j)}|^2}{12j}\ge0 .
\]
For a small angle $u$ along a generator of squared length $m_f$, only $\mathcal P_f(\mathcal R(U)-1)$ has a linear term. Evenness gives $V_f=m_fu^2/2+O(u^4)$, so $V_f/e_f=u^2/(2g_{0f}^2)+O(u^4)$ and each bare wave speed is one. At higher orders $V_Y$ also depends on the simple factors. The squares vanish together only at $U=1$, so zero magnetic energy requires flat links but allows nontrivial holonomies.

\paragraph{Light multiplets and anomalies.}
Restricting each $\mathbf{10}\oplus\overline{\mathbf5}$ gives one generation of quarks and leptons. We write $Q,\ell$ for the left-handed quark and lepton doublets and $u^c,d^c,e^c$ for the left-handed conjugates of the right-handed weak singlets. Their color and weak representations, with subscripts $6Y$, are
\[
\begin{aligned}
Q&=(\mathbf3,\mathbf2)_{1},&
 u^c&=(\overline{\mathbf3},\mathbf1)_{-4},\\
 d^c&=(\overline{\mathbf3},\mathbf1)_{2},&
 \ell&=(\mathbf1,\mathbf2)_{-3},&
 e^c&=(\mathbf1,\mathbf1)_{6}.
\end{aligned}
\]
Here $Q,u^c,e^c$ come from $\wedge^2\mathbf5$ and $d^c,\ell$ from $\overline{\mathbf5}$~\cite{GG74,BaezHuerta}. The nonzero baryon numbers are $B=1/3$ for $Q$ and $-1/3$ for $u^c,d^c$. The nonzero lepton numbers are $L_{\rm lep}=1$ for $\ell$ and $-1$ for $e^c$. Thus the charge of Sec.~\ref{sec:anomaly-a} is $\chi=5(B-L_{\rm lep})-4Y$.

These multiplets fix the one-loop slopes in Eq.~\eqref{eq:compact-tune}. Each generation contributes $\sum Y^2=10/3$, four weak doublets and four color triplets or antitriplets. At index $1/2$ per fundamental or conjugate this gives Weyl indices $T_f=(10,6,6)$ for three generations in order $Y,2,3$. With adjoint Casimirs $C_A=(0,2,3)$ we obtain $24\pi^2 B_f=11 C_A-2T_f$.

Restricting Eq.~\eqref{eq:anom-traces} gives cubic gauge anomaly cancellation~\cite{GG74}, including cancellation between quarks and leptons in the electroweak sector~\cite{BIM}. Four weak doublets per generation cancel the mod-two anomaly~\cite{Wit82}. Every $G_{\rm SM}$ bundle induces an $\mathrm{SU}(5)$ bundle, even when it does not lift to the product group. The fermion determinant thus inherits global gauge anomaly cancellation on spin manifolds~\cite{WY,DGL}.

\subsection{Counting singlets and determining handedness}\label{sec:sm-b}

We return to total momentum $3p$, where $p=\pi(1,1,1)$ and $h=|p|$ in box units [Eq.~\eqref{eq:spin-momentum}]. Counting singlets near the free threshold $3h$ requires separating them from excitations of the uniform hypercharge field. This field has no magnetic energy, but it shifts the fermion momenta. The filled sea supplies a restoring force and each triple changes the oscillator's zero-point energy.

\paragraph{States near the three-fermion threshold.}
We first localize the low states near trivial holonomy as in Sec.~\ref{sec:spin-b}. We need to resolve two energy scales, $x^{2/3}$ for color and weak isospin and $x$ for hypercharge. Both are smaller than the error $n^{-.30}$ in Eq.~\eqref{eq:band-count}.

Write the constant potential as $C=A+\theta Y$, with $A$ the color and weak fields and $\theta$ three continuous angles, distinct from the twists in Eq.~\eqref{eq:band-modes}. The holonomy $e^{i\theta_i Y}$ has period $12\pi$. As $\theta_i$ runs through $12\pi l/5$, $l=0,\ldots,4$, we obtain all five scalar twists $e^{-4\pi i l/5}\mathbf1_5$ of Sec.~\ref{sec:band-a}. Thus the same chambers suffice. Before twisting, the five eigenangles seen by the $\overline{\mathbf5}$ sum to zero and lie in $[-2.6,2.6]$. To cancel a nontrivial twist to within $.01$ modulo $2\pi$ they would all have to lie within $.01$ of the same nonzero angle, contradicting the sum rule. Equation~\eqref{eq:spin-squares} restores the gauge zero-point sum for each simple factor. Hypercharge has no roots and the total hypercharge vanishes by Gauss's law. Thus Eq.~\eqref{eq:spin-wall} still applies.

At $3p$ antiperiodicity requires odd fermion parity. A single light fermion carries hypercharge, which no gauge mode can neutralize. We retain all hypercharge-neutral triples of particles and holes at $p$. The next momentum shell and the hard matter threshold leave a gap of at least $.07$ to the remaining fast states (Sec.~\ref{sec:spin-c}).

\paragraph{The cost of carrying color or isospin.}
A triple with net color or isospin requires a compensating excitation of the constant fields. To leading order the two sets of matrices are independent, with energy scales $\lambda_j=(j g_{0j}^2)^{1/3}$ for $j=2,3$. Including their linear couplings to the fermion charges, Sec.~\ref{sec:spin-matrix-gap} gives a unique joint matrix ground state, a singlet, with gap at least $\Delta_{\rm slow}=e^{-140}\sigma/2$, $\sigma=x^{2/3}$ [Eq.~\eqref{eq:spin-gap}]. Since $\Delta_{\rm slow}\gg x$, we can resolve the hypercharge levels within this ground space. Gauss's law there requires the fermions themselves to form a singlet under both groups.

\paragraph{The hypercharge oscillator.}
To find the level spacing, vary $\theta_i$ by $d\theta_i$. Each of $n^3$ links in direction $i$ changes angle by $d\theta_i/n$, giving total squared length $nm_Y\,d\theta_i^2$. Thus Eq.~\eqref{eq:sm-gauge} gives kinetic energy $-g_{0Y}^2\nabla_\theta^2/2$ in box units. With sea potential $k|\theta|^2/2$ the frequency is $\Omega=g_{0Y}\sqrt k$. Differentiating Eq.~\eqref{eq:spin-sea} twice and using $\sum Y^2=10$ gives
\begin{equation}
 k=\frac{10}{3\pi^2}\int_0^\infty
 \left[1-\left(\sum_{m\in\mathbb Z}(-1)^m e^{-tm^2}\right)^3\right]dt .
 \label{eq:sm-spring}
\end{equation}
Indeed $\partial_a^2 f_t(a)=\partial_t f_t(a)$ in Eq.~\eqref{eq:spin-sea}. Summing curvatures over directions gives $\partial_t f_t(\pi)^3$. We subtract one from the cube before integrating by parts, so the boundary term vanishes. Cubic symmetry gives one third of the sum in each direction.

Even a neutral triple $\mathcal T$ changes the restoring force. Let $Y_i$ be its three hypercharges, reversing signs for holes. Neutrality cancels the linear term in $\sum_i|p+Y_i\theta|$. The quadratic term adds $\sum_iY_i^2|\theta_\perp|^2/(2h)$ to the potential, where $\theta_\perp$ is the component perpendicular to $p$. Both transverse frequencies become $R_{\mathcal T}\Omega$, where
\[
 R_{\mathcal T}=\sqrt{1+\sum_iY_i^2/(hk)}.
\]
The longitudinal frequency remains $\Omega$. Thus the zero-point energy changes by $\Omega(R_{\mathcal T}-1)$, while exciting the oscillator costs at least $\Omega$.

To bound the shift, split Eq.~\eqref{eq:sm-spring} at $t=1/8$. Below this point Poisson summation gives $0<f_t(\pi)<5\times10^{-8}$. Above it the zero winding cancels. For $w\in\mathbb Z^3$, summing $-(-1)^{w_1+w_2+w_3}e^{-|w|^2/8}/|w|^2$ over $0<\|w\|_\infty\le10$ gives $2.394356$ to six decimals. Counting $24l^2+2$ vectors at maximum norm $l$ bounds the tail by $26e^{-121/8}/(1-e^{-23/8})$. Thus $.8508<k<.851$.

We will need the vacuum wave function for the current measurement of Sec.~\ref{sec:gs}. We therefore retain the residual quadratic term in the matter energy $\nu_F\sum_i\operatorname{tr}_5(C_i^2)/2$ of Sec.~\ref{sec:spin-c}, $|\nu_F|\le10^{-14}$ [Eq.~\eqref{eq:flat-jets}]. The adjoint frequencies are independent of $\theta$. Since $\operatorname{tr}_5(A_iY)=0$ and $\operatorname{tr}_5Y^2=5/6$, we use
\[
 k_{\rm eff}=k+\tfrac56\nu_F,\qquad
 \Omega_{\rm eff}=g_{0Y}\sqrt{k_{\rm eff}} .
\]
Equation~\eqref{eq:compact-tune} puts both $\Omega$ and $\Omega_{\rm eff}$ between $.405x$ and $.406x$. Differentiating $g_{0Y}(\sqrt{k+\sum_iY_i^2/h}-\sqrt k)$ shows that replacing $k$ by $k_{\rm eff}$ changes each shift by less than $2\times10^{-8}x$.

\paragraph{Counting the singlets.}
We can now compare the singlet shifts with the oscillator gap. A color epsilon tensor contracts three triplets or three antitriplets. A Kronecker delta contracts a triplet--antitriplet pair, leaving a colorless field. The remaining possibility is three colorless fields. Requiring zero total hypercharge and either zero or two weak doublets leaves the triples below and their conjugates. Two doublets contract uniquely with the weak epsilon tensor.

Bars denote holes. The counts exclude conjugate rows, which have identical multiplicities and shifts. To isolate a state whose rotation phase distinguishes the two chiralities we single out states of odd fermion parity in each generation. Each generation then contributes one excitation, identified by its conserved hypercharge (Sec.~\ref{sec:band-a}) since the ten particle and hole charges $6Y$ are distinct.

\begin{center}
\begin{tabular}{lrrr}
\hline\hline
Triple & $\sum (6Y)^2$ & All parities & Three odd\\
\hline
$d^c d^c u^c$ &24&18&3\\
$d^c\ell Q$ &14&27&6\\
$\ell\ell e^c$ &54&18&3\\
$d^c\overline{u^c}\overline{e^c}$ &56&27&6\\
$d^c\bar Q\bar Q$ &6&9&3\\
$\ell\overline{u^c}\bar Q$ &26&27&6\\
\hline\hline
\end{tabular}
\end{center}

For three distinct species there are $3^3$ assignments, of which $3!$ use each generation once. In $d^c d^c u^c$ and $\ell\ell e^c$ the repeated species contract antisymmetrically. Equal momenta and spins then require symmetric generation labels by Fermi statistics, giving $\binom{4}{2}\times3=18$ assignments. In $d^c\bar Q\bar Q$ the two epsilon tensors give a symmetric product. The $\bar Q$ generation labels must be antisymmetric, giving $\binom{3}{2}\times3=9$. In either case using each generation once leaves three choices for the unrepeated species.

Including conjugates gives 252 singlets, of which 54 are odd in all three generations. For $\mathrm{SU}(5)$ the counts were 54 and 12. The largest shift satisfies $R_{\mathcal T}-1\le\sqrt{1+56/(36hk)}-1<.16$. Thus through excitation energy $3h+\Omega/2$ the oscillator approximation gives one ground state per singlet and no oscillator excitations.

\paragraph{Separation from higher levels.}
Mixing with excited matrix states can shift a singlet even when the matrix gap is large. To count levels we must bound this shift on the much smaller scale of the hypercharge spacing. The retained Hamiltonian in Eq.~\eqref{eq:spin-interior} is $H_s+H_b+M_2$. Here $H_s$ sums the two matrix Hamiltonians including the linear couplings. The corrected oscillator $H_b$ has ground energy $E_b+\Delta_Y$, with $E_b=3\Omega_{\rm eff}/2$ and $\Delta_Y$ zero in the vacuum or the triple shift evaluated at $k_{\rm eff}$. The remaining quadratic terms $M_2$ contain $A^2$ or $A\theta$.

Let $P_s$ project onto the joint matrix ground state of energy $E_s\le100\sigma$. In each species block decompose the retained amplitude of Sec.~\ref{sec:spin-c} as $\xi=u+w+v$, with $v=(1-P_s)\xi$ and $u,w$ the oscillator ground and excited components of $P_s\xi$. Only $u$ contributes to the predicted count. The shift $\Delta_Y$ acts diagonally in these blocks. We need species conservation only in the retained Hamiltonian.

Projection can give $u,w,v$ tails outside the region where the error estimates hold. Before decomposing $\xi$ we therefore restrict the error densities of Eq.~\eqref{eq:spin-rem} to $|\theta|\le2b$, $|A|\le2c$. The inner radii $(b,c)$ of Sec.~\ref{sec:spin-c} are $(2.4\cdot10^{-40},2\cdot10^{-79})$ in the vacuum and $(3.4\cdot10^{-42},4.6\cdot10^{-83})$ for triples. Restrict only $A$ in $M_2$. No derivative acts on these cutoffs. Writing $t^2=|A|^2+5|\theta|^2/3$ as in Sec.~\ref{sec:spin-c} and omitting $x^{1.3443}$ gives a restricted error form $R'$ obeying $R'[\xi]\le3\sum_{i=u,w,v}R'[i]$.

For the matrix excitations $v$ we use the form bounds $H_s\ge.1|A|$ and $H_b\ge.4|\theta|^2$. Section~\ref{sec:spin-c} gives $-M_2\le10^{13}|A|^2$ in the vacuum and $-M_2\le10^{15}|A|^2+10^8|A||\theta|$ for triples. Completing a square gives $-M_2\le D|A|^2+.10H_b$ with $D=10^{13},6.36\times10^{16}$ respectively. The positive matrix kinetic and quartic terms are bounded by $K_s H_s$ with $K_s=1,10001$ respectively. Hence
\[
\begin{aligned}
 -M_2[v]+3R'[v]&\le\epsilon_s H_s[v]+.13H_b[v],\\
 \epsilon_s&=27\cdot10^{12}K_s b^2+60Dc+10^{-75},\\
 100\sigma\epsilon_s&<.23\Delta_{\rm slow}.
\end{aligned}
\]
Indeed $t^2<9b^2$ on the support of $R'$, and $|A|^2\le2c|A|$ on that of $M_2$. With $t^3\le4(|A|^3+|\theta|^3)$ and $B(t)\le10^{-7}t^2$, the $A$ contributions from these scalar errors and the $x^{.687}$ matrix kinetic error together cost less than $10^{-75}H_s$.

Within $P_s$ the $A\theta$ term averages to zero by gauge invariance. The $A^2$ term preserves species and leaves the oscillator unchanged, so it cannot mix $u$ and $w$. Its projection has norm below $8\times10^{27}\sigma^2$ by the coefficient bound $10^{21}$ and $\langle |A|^2\rangle\le8\cdot404^2\sigma^2$ of Sec.~\ref{sec:spin-e}. To bound the vacuum wave function more accurately we keep this projected scalar $q_*$ explicitly. For triples we set $q_*=0$. Mixing with $v$ obeys, for $i=u,w$,
\[
\begin{aligned}
 2|\langle v,M_2 i\rangle|
 &\le\tfrac18\Delta_{\rm slow}\|v\|^2+8\|M_2 i\|^2/\Delta_{\rm slow},\\
 \frac{8\|M_2 i\|^2}{\Delta_{\rm slow}}
 &\le10^{135}x^2\|i\|^2+10^{125}\sigma H_b[i],
\end{aligned}
\]
using $\langle|A|^4\rangle\le10^{16}\sigma^4$, $|\theta|^2\le3H_b$ and $\Delta_{\rm slow}^{-1}<10^{63}/\sigma$.

\paragraph{Errors within the matrix ground state.}
To resolve the oscillator gap we need an absolute error bound on $u$. For normalized $u$, each angular variance is at most $g_{0Y}^2/(2\Omega_{\rm eff})<x$. Hence $\langle t^4\rangle<10^4x^2$ and we use $B(t)\le10^{262}t^4$. Gaussian integration bounds the $|\theta|^2$ moment of the angular kinetic density by $100x^2$. Moments of $|A|/\sigma$ through degree eight are below $10^{40}$ even weighted by the matrix energy density divided by $\sigma$ (Sec.~\ref{sec:spin-e}). Thus $3R'[u]$ is bounded by
\[
\begin{aligned}
 &10^{125}(\sigma^3+x\sigma)+10^{59}x^{3/2}+10^{269}x^2\\
 &\qquad +10^4x^{.687}\sigma <.00004\sigma^2 .
\end{aligned}
\]
The first term includes the matrix energy weighted by $|\theta|^2$ and the oscillator energy weighted by $|A|^2$.

For oscillator excitations $w$ a relative bound suffices. We keep the matrix moments and use $|\theta|^3\le2b|\theta|^2$ on the cutoff and $B(t)\le10^{-7}t^2$. Pure matrix terms cost below $10^{60}\sigma^2\|w\|^2$. Total losses are below $.04H_b[w]$. Since $H_b[w]\ge2.5\Omega_{\rm eff}\|w\|^2$, reserving $.01H_b[w]$ and subtracting $E_b$ leaves a gap above $.85\Omega_{\rm eff}$.

Combining these bounds leaves a penalty for every component outside $u$. We subtract $e_*=0$ in the vacuum or $3h$ for triples, together with the common matrix and oscillator energies. The two mixing bounds and the diagonal loss use less than half the matrix gap, leaving room for $E_b$, $|q_*|$ and $e^{-280}H_s$ on $v$. Restoring the penalties for discarded fast states $\eta$ and exterior states $\psi_e$ in Eq.~\eqref{eq:spin-interior} gives, for normalized $\psi$,
\begin{align}
 &(\mathcal H-e_*-E_s-E_b-q_*)[\psi]\nonumber\\
 &\quad\ge\Delta_Y[u]+.85\Omega_{\rm eff}(1-\|u\|^2)
 +\mathcal B_{\rm SM}-\mathcal E,\label{eq:sm-compress}\\
 &\mathcal B_{\rm SM}
 =.0008\|\eta\|^2+.01H_b[v+w]+e^{-280}H_s[v],\nonumber\\
 &\mathcal E=
 \begin{cases}
 .00035\sigma^2 & \text{vacuum},\\
 9\times 10^{27}\sigma^2 & \text{triples}.
 \end{cases}\nonumber
\end{align}
Here $10^{237}x^2+x^{1.3443}<.00003\sigma^2$. For the upper bound we lift the ground products as in Sec.~\ref{sec:spin-e}, tapering from half the radii $x^{.55}$ in $A$ and $x^{.4}$ in $\theta$. The degree-200 matrix moment and Gaussian tails give losses below $x^4$ in squared norm and energy, yielding $\Delta_Y+\mathcal E$ after the same subtractions.

\paragraph{Counting lattice levels.}
We apply the min--max principle in each symmetry sector. Projection onto $u$ and lifting preserve generation charges, parities and rotation eigenvalues. Projection has rank at most one for the vacuum and at most 252 at $3p$. Any larger trial space contains a vector with $u=0$, incurring the gap in Eq.~\eqref{eq:sm-compress}. For the $j$th shift choose in any $j$-dimensional trial space a unit vector with $u$ orthogonal to the first $j-1$ model states. Since $\Delta_Y<.16\Omega_{\rm eff}$, the right side is at least the $j$th shift minus $\mathcal E$. Lifting the first $j$ states gives the matching upper bound.

Thus the vacuum is unique with gap above $.1x$. Subtracting its energy costs at most $18\times10^{27}\sigma^2<2x^{1.26}$ in combined errors including $|q_*|$. Returning to $k$ gives 252 levels, ordered with multiplicities, within $3x^{1.26}+2\times10^{-8}x$ of
\begin{equation}
 3h+\Omega(R_{\mathcal T}-1) .
 \label{eq:sm-line}
\end{equation}
All other levels at $3p$ lie above $3h+.8\Omega$. The window through $3h+\Omega/2$ thus contains exactly these 252 states and lies below $16.34$ even on the coarsest lattice. This window also contains all 54 $\mathrm{SU}(5)$ levels of Sec.~\ref{sec:spin-a}, whose shifts are of order $x^{4/3}$ [Eq.~\eqref{eq:spin-energy}]. We narrow the window here because a single longitudinal hypercharge quantum costs only $\Omega_{\rm eff}<.406x$.

\paragraph{Handedness.}
The generation hypercharges let us distinguish the theory from its reflection. Among the 54 states odd in every generation, the charges $(-4,6,-2)$ in the $6Y$ convention select a single state. Its nonzero projection onto the model space is proportional to $u^c_1 e^c_2 \overline{d^c}_3$, from the conjugate of $d^c\overline{u^c}\,\overline{e^c}$. The oscillator ground state is invariant under rotations about $p$. Thus for an active $2\pi/3$ rotation the helicities $(-1/2,-1/2,+1/2)$ give phase $e^{i\pi/3}$ relative to the vacuum, as for $T_1T_2 f_3$ in Eq.~\eqref{eq:spin-phase}. Reflection followed by a proper rotation restoring the momentum conjugates this phase at fixed charges.

This measures angular momentum modulo three. To infer constituent helicities, assume one helicity $\pm1/2$ per species and generation and multiplicative rotation phases (Sec.~\ref{sec:spin-a}). Each assignment of distinct generations to $d^cd^cu^c$, $d^c\ell Q$ and $\ell\ell e^c$ has phase $-1$, requiring all three signs to agree. Varying the assignments relates all five multiplets in all three generations. Conjugate triples likewise give a common hole helicity. The phase of $u^c_1e^c_2\overline{d^c}_3$ then fixes particle helicity $-1/2$ and hole helicity $+1/2$.

\paragraph{Vacuum fluctuations for the current measurement.}
To normalize the Wilson loop source of Sec.~\ref{sec:gs} we compare vacuum expectations. Equation~\eqref{eq:sm-compress} and the trial upper bound give $.85\Omega_{\rm eff}(1-\|u\|^2)+\mathcal B_{\rm SM}\le.0007\sigma^2$. For any operator of norm at most one, replacing $\xi$ by $u/\|u\|$ in its quadratic form costs at most $3\sqrt{1-\|u\|^2}<x^{.04}$ by Cauchy--Schwarz. The same estimate follows for $\mathrm{SU}(5)$ from Eq.~\eqref{eq:spin-compress}.

Here $\|\eta\|<\sigma$. The exterior penalty $1.5\times10^{-80}$ exceeds the vacuum energy $E_g<10^{-82}$, so the localization error $10^{237}x^2$ gives $\|\psi_e\|\le10^{159}x$. The matrix ground moments on $u,w$, the bound on $H_b[v+w]$ and $10H_s[v]<x$ give $\|t\xi\|\le10^3\sqrt x$. The transverse Gaussian has root mean square radius at most $n^2$. Telescoping along closed paths $\Gamma$ as in Sec.~\ref{sec:spin-e} and using unitarity on discarded components gives
\begin{equation}
 \left\langle\max_{|\Gamma|\le100n}
 \|U_\Gamma-1\|_{\rm F}^2\right\rangle^{1/2}
 \le10^{10}\sqrt x .
 \label{eq:sm-loop}
\end{equation}

\subsection{Electroweak spectral flow and the limits of the selection rule}\label{sec:sm-c}

The $\mathrm{SU}(5)$ index counts net crossings by multiplet. Baryon and lepton number vary within each multiplet, so we must also identify which quarks and leptons cross zero energy.

\paragraph{Continuum selection rule.}
A bundle for the quotient need not lift to separate $\mathrm{SU}(3)$, $\mathrm{SU}(2)$ and $U(1)$ bundles~\cite{Tong,AnberPoppitz}. The weak block of the $\mathrm{SU}(5)$ fundamental always defines a rank-two bundle $E_2$. Write $F_{E_2}=F_2+\tfrac12 F_Y\mathbf1_2$ for its field strength, with $F_2$ traceless and $F_Y=\operatorname{tr}_2 F_{E_2}$ the hypercharge field strength. On the oriented flat spacetime torus of Sec.~\ref{sec:anomaly-a}, weighting the index by baryon or lepton number gives, per generation,
\[
\begin{aligned}
 \Delta B=\Delta L_{\rm lep}
 &=\frac1{8\pi^2}\int\left[
 \operatorname{tr}_2(F_2\wedge F_2)-\tfrac12 F_Y\wedge F_Y\right]\\
 &=-\int c_2(E_2).
\end{aligned}
\]
The three colors of $Q$ with $B=1/3$ give the same weak coefficient as $\ell$ with $L_{\rm lep}=1$. The color contribution to $\Delta B$ cancels between the two components of $Q$ and the weak singlets $u^c,d^c$. The hypercharge coefficients are
\[
\begin{aligned}
 \sum B Y^2 &=2(1/6)^2-(2/3)^2-(1/3)^2=-1/2,\\
 \sum L_{\rm lep}Y^2 &=2(1/2)^2-1=-1/2 .
\end{aligned}
\]
The bracket equals $\operatorname{tr}_2(F_{E_2}\wedge F_{E_2})-\operatorname{tr}_2 F_{E_2}\wedge\operatorname{tr}_2 F_{E_2}$, giving minus the second Chern number after integration and normalization. The change is integral even when the weak and hypercharge contributions are separately fractional~\cite{AnberPoppitz}. With $F_Y=0$ a unit of weak topological charge gives one unit each of baryon and lepton number per generation~\cite{thooft}, hence $\Delta B=\Delta L_{\rm lep}=3$ in three generations.

\paragraph{The mixed-flux cycle.}
The quotient lets the commuting fluxes in Eq.~\eqref{eq:anom-cycle} give unit topological charge. With $P_i$ projecting onto component $i$ of the fundamental, the magnetic generator $m=P_4-P_5$ is purely weak. The electric generator $h_{\rm el}=P_4-P_1$ decomposes as
\[
 h_{\rm el}=\operatorname{diag}(-2/3,1/3,1/3,0,0)+m/2+Y ,
\]
where $Y$ acts in the fundamental. A commuting electric generator closing in $\mathrm{SU}(2)$ alone would be an integer multiple of $m$, giving even charge since $\operatorname{tr}_5(m^2)=2$. Here $e^{i\pi m}$ is $-1$ in the weak block, yet $e^{2\pi i h_{\rm el}}=1$~\cite{Tong,AnberPoppitz}. Hypercharge is purely electric, so $F_Y\wedge F_Y=0$. The weak contribution is $\operatorname{tr}_5(mh_{\rm el})=1$.

The four upward crossings per generation [Eq.~\eqref{eq:anom-ladder}] realize this index. The weights $15,24,34$ give the three colors of $Q$ and $\bar4$ gives $\ell$, with zero total gauge weight. They add $3(1/3)=1$ unit of baryon number and one of lepton number.

For comparison, on prescribed links the permutation $1\to5\to4\to1$ takes $(m,h_{\rm el})$ to $(P_1-P_4,P_1-P_5)$ at fixed $\mathrm{SU}(5)$ index. It conjugates the matter Hamiltonian and occupation projectors but lies outside $G_{\rm SM}$. The crossings $12,13,45,\bar1$ now produce $u^c,u^c,e^c,d^c$, giving $\Delta B=\Delta L_{\rm lep}=-1$ per generation.

\paragraph{Dynamical preparation in the subgroup.}
With dynamical links we compare the original mixed cycle with the zero-index control $h_{\rm el}'=P_2-P_1$ of Sec.~\ref{sec:anom-control}. Both remain source free. The electric flux is divergence free in every factor. On uniform diagonal plaquettes the derivatives of the class functions $V_f$ are diagonal, so opposite forces cancel. The unchanged matter Hamiltonian and boundary transition allow the same neutral preparation and orbital evolution bound~\eqref{eq:anom-transfer} as in Sec.~\ref{sec:anomaly-c}.

For the packet~\eqref{eq:anom-packet} we rescale each factor's metric by $x^2/e_f$ and extend the wave function by $G_{\rm SM}$ equivariance. This keeps the kinetic term $-nx^2\Delta/2$. The stabilizer is the same torus. Restricting the roots preserves the lower bound $1/(10n)$ on nonzero singular values of the orbit derivative. We use the Gaussian $\psi_0$ of Sec.~\ref{sec:anomaly-d} with the magnetic term of Eq.~\eqref{eq:sm-gauge} in Eq.~\eqref{eq:anom-osc}.

It remains to check that unequal couplings preserve the separation and growth bounds for the gauge fluctuations. The weight in Sec.~\ref{sec:anomaly-d} is $\mathcal W=\sum_f(x/\sqrt{e_f})\,\mathcal P_f$. The Hessian of $x^2\sum_f V_f/e_f$ at the identity is the rescaled metric. The plaquette displacement has operator norm below $7/n^2$ and $14<x^2/e_f<45$, giving the same magnetic stiffness bound $K_B\ge-39$. The magnetic energy in the 12 plane is separately stationary, so its Hessian annihilates planar gauge gradients. This Hessian is time independent and preserves root spaces. It can mix diagonal fields, on which the electric flux acts trivially. The remaining plaquettes equal the identity and give the covariant curl square. Thus the normal modes still separate. For either cycle the electric generator has root differences of magnitude at most two, so the packet norm error up to a common phase stays below $10^{-4}n^{-1.4}$ through physical time $10L$.

\paragraph{Measuring baryon and lepton number.}
To measure either charge we subtract the filled-sea occupations and weight each difference by the orbital's baryon or lepton number. After closing the cycle we use the projectors of Sec.~\ref{sec:anom-control} with separate color and weak frames of joint determinant one. Both cuts, $|E|<4$ and $|E|\le.030n$ in box units, retain paired levels together. The partners have the same species and each pair retains a total occupation of one in Weyl evolution, giving zero net charge.

This leaves a net gain of twelve fermions in the mixed cycle. In the control the electric generator lies in the color algebra. The upward crossings $15,24$ and downward crossings $14,25$ all belong to $Q$. Equation~\eqref{eq:anom-failure} gives, simultaneously at both cuts,
\[
 (\Delta B,\Delta L_{\rm lep})=
 \begin{cases}
 (3,3) & \text{mixed cycle},\\
 (0,0) & \text{zero-index control},
 \end{cases}
\]
with failure probability below $10^{-6}n^{-2.8}$ per preparation. The smaller cut uses just 48 light orbitals, two per magnetically charged weight in three generations. The larger extends above the mirror scale $n\gamma$. Neither restricts the total packet energy, of order $x^{-2}/L$.

\paragraph{Baryon number modulo three.}
Both measurements give multiples of three, but unobserved modes could carry compensating charge. We therefore test microscopic conservation of $B$ modulo three separately. Consider a product of even on-site matter unitaries commuting with each site gauge transformation and with the unprojected matter Hamiltonian for all subgroup links. Suppose it acts by a constant phase on the $\mathrm L$ creators of each species in each generation, with doublet phases $u_{Q,A},u_{\ell,A}$.

To test this symmetry we use the slow cycle of Sec.~\ref{sec:anom-control}. Straight transports preserve species, the smooth frame lies in the weak block and the prescribed links and closing rotations lie in the subgroup. The nonzero single-generation amplitude adding $15,24,34,\bar4$ in the proof of Eq.~\eqref{eq:anom-phase} requires $u_{Q,A}^3u_{\ell,A}=1$ for each $A$. The conventional action of $\exp(2\pi i B/3)$ gives $\exp(2\pi i/9)$ on $Q$ and one on $\ell$, violating this condition. This excludes such on-site realizations. The argument does not cover link-dependent rotations, symmetries defined only on physical states or emergent symmetries.

Indeed the symmetries used in counting allow baryon violation in one generation. For light Weyl fields $T_A,F_A$ in the $\mathbf{10},\overline{\mathbf5}$ the dimension-six operator
\[
 \sum_A\epsilon_{abcde}(T_A^{ab}T_A^{cd})(T_A^{ef}F_{A,f})
 +\mathrm{h.c.}
\]
respects gauge invariance, generation hypercharges and parities, and generation permutations. Spinor indices contract antisymmetrically in each pair. Its $QQQ\ell$ component changes baryon and lepton number by one. The prepared cycles determine neither its coefficient nor a vacuum tunneling rate.

\paragraph{Scope of the subgroup result.}
On all eleven lattices hypercharge is dynamical. After the change of basis in Sec.~\ref{sec:patch}, states through $0.995E_{\rm mir}$ share a common vacuum of the rotors and other heavy modes at almost every admissible link configuration where their wave functions are nonzero. This vacuum may depend on the links. Since $B_Y<0$, continuing Eq.~\eqref{eq:compact-tune} indefinitely at fixed positive $g_{0Y}(n_b)$ would eventually give a nonpositive inverse squared coupling. This finite sequence does not settle triviality. We include no light Higgs doublet or Standard Model Yukawa couplings and do not fit measured parameters.

\SupplementSection{Propagation and approximate microcausality}{sec:prop}

The light kinetic term gives unit speed near zero momentum. Yet the Hamiltonian allows hops almost halfway around the coarsest lattice. Even a small hopping amplitude could matter if many paths add coherently. A Lieb--Robinson bound~\cite{LR,NSYF,NSY} based on range and strength alone gives too large a velocity. In particular, the plaquette strength grows as $x^{-2}$ even though the bare gauge waves have unit speed. We use the dispersion for the fast fermions, the small factor $\delta$ for the auxiliary sector and a bound on the flux of electric and magnetic energy for the gauge field.

\subsection{The spacelike commutator}\label{sec:prop-bound}

We test whether a disturbance $B$ can influence a distant measurement $A$ in either theory on the finite sequence of Sec.~\ref{sec:scales}, with $\delta=62204\times10^{-48}$. Take gauge-invariant $A,B$ of even fermion parity and norm at most one. Specify norms and supports $X,X_B$ before imposing Gauss's law. Use Euclidean distance $d$ on the torus of sites and link midpoints.

For $|t|\le L$ and normalized physical initial states in the spectral subspace through excitation energy $n^{0.1}/L$, the norm of the commutator acting on the state is at most $2\times10^{-50}$ outside the light cone enlarged by less than $.00189L$. For $0\le A\le1$ and unitary $B$ this bounds the change in detection probability $\langle B^\dagger[A(t),B]\rangle$. The disturbance can inject arbitrarily high energy.

\paragraph{Quantitative bound.}
Measure time and distance in lattice units. Write $s=t/a$, $H_a=aH$, $\alpha_s(A)=e^{isH_a}Ae^{-isH_a}$ and $X[r]$ for the closed $r$-neighborhood of $X$. Let $\Pi_*$ project onto physical states through excitation energy $a\Delta E=\theta^2/(4h)$, where
\begin{equation}
\begin{aligned}
 h&=x^2<10^{-847},& \theta&=10^{-344},\\
 T&=208\times10^{42},& U_0&=4115\times10^{38}.
\end{aligned}
\label{eq:prop-scales}
\end{equation}
Here $x$ is fixed by Eq.~\eqref{eq:compact-mesh} and $n^{-.9}<\theta^2/(4h)$. The larger band defining $\Pi_*$ is convenient for estimating field fluctuations. To bound the excess over unit speed we localize the observable in steps of duration $\tau\le T$. Each step costs a fixed margin and a further distance $I$ each time we move the boundary. We wait at most $U_0$ between moves, less at first to keep the fields needed at the boundary within the layer tested below. Put $A_*=1583\times10^{35}$, $I=A_*+2\times10^{37}$ and $D_*=4A_*+4\times10^{38}$. For $\tau>0$ take the least $k=k(\tau)$ with $\sum_{i=1}^k\min(iI/2,U_0)\ge\tau$. The excess per step is $c(\tau)=D_*+(k+1)I$, $c(0)=0$. Writing $|s|=qT+\tau$, $0\le\tau<T$, we obtain for $|s|\le n$
\begin{align}
 r_{\rm cone}(s)&=|s|+q c(T)+c(\tau),
 \label{eq:prop-margin}\\
 d(X,X_B)>r_{\rm cone}(s)&\ \Longrightarrow \|[\alpha_s(A),B]\Pi_*\|\le2\times10^{-50}.
 \label{eq:prop-comm}
\end{align}
The excess is nondecreasing. The sum defining $k$ is $l(l+1)I/4+(k-l)U_0$ for $l=\min(k,\lfloor2U_0/I\rfloor)$. At $s=n=2^j n_b$, $0\le j\le10$, the excess is at most $.001887971095n$, largest as a fraction at $j=0$. At the inverse mirror scale $s=1/\gamma$ it is at most $.002674261603/\gamma$. At $t=L/3$ opposite sites lie at least $.166013410996L$ beyond the cone.

\subsection{Localization for one time step}\label{sec:prop-step}

In one step we replace $J=\alpha_\tau(A)$ by an observable $A_0$ inside the enlarged cone. This replacement need only work when the fields in a layer just inside the cone are small. For any even Hermitian contraction $A$ on $X$ and $0<\tau\le T$, let $\mathcal W=(X[\tau+c(\tau)])^{\rm c}$ be the exterior. Let $G$ project onto states passing the field test below in $\mathcal W[10T]\setminus\mathcal W$ ($G=1$ for empty exterior). We construct an even Hermitian contraction $A_0$ supported outside $\mathcal W$ with
\begin{equation}
 \|(1-G)\Pi_*\|,\quad \|(J-A_0)G\|\le b,
 \qquad b=4\times10^{-178}.
 \label{eq:prop-step}
\end{equation}
On the initial band the test fails with probability at most $b^2$. The second bound holds on the whole range of $G$, with no energy restriction on the exterior. To prove it we cut interactions across the moving boundary and follow each deleted term back towards $A$. Once we have bounded the gauge fields at the cut, the argument has three steps. We first confine the support needed to prepare a local matter term. This gives a bound on the speed of matter at identity links. We then restore the gauge couplings, treating lattice Maxwell waves exactly at leading order. Section~\ref{sec:prop-iterate} combines steps without testing the disturbed state.

\paragraph{Field normalization.}

To match electric and magnetic units, multiply the metric of Sec.~\ref{sec:compact} on factor $f$ by $h/e_f=hb_f$. With orthonormal left derivatives $\partial_\ell$, denote the rescaled electric fields by $E_\ell=-ih\partial_\ell$, distinct from the generators $E_\ell^\alpha$ of the Letter. Choose plaquette fields $F_p$ giving gauge energy
\[
 (2h)^{-1}\left(\sum_\ell |E_\ell|^2+\sum_p |F_p|^2\right).
\]
For $\mathrm{SU}(5)$ take real and imaginary parts of entries of $\sqrt{hb_5/5}\,(U_p-1)$. For the subgroup take the same differences in the six-dimensional representation with weight $\sqrt{hb_Y/6}$ and in the adjoints $j=2,3$ with weights $\sqrt{h(b_j-b_Y)/(12j)}$, real by the coupling bounds $e_j<e_Y$. The adjoint characters $|\operatorname{tr}U_{(j)}|^2-1$ give
\[
 |F_p|^2/(2h)=b_Y V(U_p)+\sum_{j=2,3}(b_j-b_Y)V_j(U_p).
\]
The quadratic magnetic energy makes $\partial_\ell F_p$ isometric at identity for each $\ell\in p$, hence everywhere by unitary transport. This gives unit wave speed in the linearized equations.

\paragraph{Field moments on the initial band.}
To bound large fluctuations, collect all ordered products of $k$ real components $Z_i$ of $E,F$, including repetitions, in a column $\mathbf W_k$, with $\mathbf W_0=1$. We claim
\begin{equation}
 \|\mathbf W_k\Pi_*\|\le(.71\theta)^k,
 \qquad k\le k_*=2000 .
 \label{eq:prop-words}
\end{equation}
First bound the ground energy by $1300n^3$, omitting scalar subtractions. Use empty fermions, constant registers and the square root of the gauge-averaged product of link probabilities proportional to $(1-\operatorname{dist}(U,1)/x)_+^2$ in the original metric. A norm over rotations cannot increase gradient energy. Radial integration in dimension $\le24$ with exponential Jacobian in $[1/2,1]$ gives squared gradient $\le650/x^2$ per link. Before averaging the four link lengths bound the unweighted trace potential by $(4x)^2/2$. Thus $3(650\cdot.07/2+50\cdot8)+1<1300$ suffices. For the full matter sum $H_{\rm m}$ in lattice units, again without scalar subtractions, $\|H_{\rm m}\|\le3242n^3$. Each axial function of a unitary shift has norm below four by integrating its slope. Use total rank $\le3^3\cdot30n^3$ in a singular value decomposition of the bilinears and include the $h_j$.

We will also need the field equations when we cut interactions at a moving boundary. Allow deletion of Hermitian matter terms and multiply the link and face energies by $b_\ell,b_p\in[0,1]$, respectively. These weights are one for the full Hamiltonian. With $D_{p\ell}=\partial_\ell F_p$ the field equations are
\[
\begin{aligned}
 \dot E_\ell&=-\sum_{p\ni\ell} b_p D_{p\ell}^* F_p+hJ_\ell,\quad J_\ell=-\partial_\ell H_{\rm m},\\
 \dot F_p&=\sum_{\ell\in p} b_\ell D_{p\ell}E_\ell+hR_p,\quad
 R_p=-\tfrac i2\sum_{\ell\in p}b_\ell\partial_\ell^2F_p .
\end{aligned}
\]
We sum over components. Any $j$ prescribed derivatives of $J,R$ are bounded by $10^{360+240j}$. Indeed each density $h_y$ has strength below $10^{-35}$, at most $(2r_H+1)^3$ cells with generators below $10^{127}$ by register degree and mode count, and paths of length $\le3r_H$. Each derivative costs at most $10^{240}$ times strength. There are $n^3<10^{146}$ centers and fewer than $10^{12}n^3(2M+1)$ axial terms with no repeated link.

We induct on $k$. Differentiate $\mathbf W_k/B^k$, $B\ge.7\theta$, moving multipliers left by $[E_i,C]=-ih\partial_i C$. With no derivatives on $D$, the link-face coupling has norm $<10^4$ by isometry and bounded incidence. If $j$ preceding electric fields differentiate a source or $j\ge1$ differentiate $D$, the respective relative bounds are $10^{360+240j}(10^{83}h/B)^{j+1},\quad 10^6(10^{85}h/B)^j.$ Each lost index contributes at most $\sqrt{2000n^3}<10^{75}$ in column norm, with $10^8$ for signs, positions and factors of two. A derivative of $D$ costs $10^2$ and retains the replaced field. Hence Eq.~\eqref{eq:prop-words} through length $k$ gives $\|[H_a,\mathbf W_k]\Pi_*\|<10^{20}B^k$ at $B=.71\theta$. Apply $\sum Z_i^2=2h(H_a-H_{\rm m})$ to the products. Since $H_a$ preserves the band with restricted norm $\le1300n^3+\theta^2/(4h)$, the squared norm at length $k+1$ is bounded by $B^{2k}$ times
$\theta^2/2+2h(4542n^3+10^{20})<B^2$.

\paragraph{A test confined to the layer.}
We need a test independent of the state on either side of the layer. Retain links by midpoint and faces with all four links retained. Let $G$ project onto $\mathbf W_{k_*}^\dagger\mathbf W_{k_*}\le(.90\theta)^{2k_*}$ there. The component sum gives gauge invariance and the electric terms give ellipticity, hence smooth layer eigenvectors. The moment bound gives $\|(1-G)\Pi_*\|\le(.71/.90)^{2000}<b$. For unit $\psi$ in $G$ put $M_k=\|\mathbf W_k\psi\|^2$, $C=\sum_i Z_i^2$. By Cauchy--Schwarz,
\[
\begin{aligned}
 C^2&=\sum_i Z_i C Z_i+\tfrac12\sum_i[Z_i,[Z_i,C]],\\
 M_{k+1}^2&\le M_k(M_{k+2}+10^{60}h^2 n^3M_k).
\end{aligned}
\]
Each Casimir commutes with its components. The other double commutators differentiate incident matrices twice. For $M_k/(.90\theta)^{2k}$ the correction coefficient is below $10^{-100}$. These ratios are bounded by $w_k=1+.001k(k_*-k)/k_*^2$, since an interior maximum relative to $w_k$ contradicts $w_k^2-w_{k-1}w_{k+1}\ge.001/k_*^2$ in the recurrence. Thus $\|\mathbf W_k G\|\le(.91\theta)^k$.

\paragraph{Removing interactions across a moving boundary.}
Work backwards from the final observable, increasing its allowed radius at each interval. Scale $\min((i+1)I/2,U_0)$, $0\le i<k=k(\tau)$, proportionally to durations $\Delta_i$ summing to $\tau$. For $0\le i\le k$ set
\[
 t_i=\sum_{j<i}\Delta_j,\quad D_i=t_i+D_*+(i+1)I,\quad
 \mathcal W_i=\mathcal W[D_i].
\]
During interval $i$ delete Hermitian matter terms crossing the boundary of $\mathcal W_i$ by their full supports before averaging, pairing each hop with its adjoint. To control the flux at the cut, suppress both gauge energies in a strip widening at unit speed. Smooth the distance $d$ to $\mathcal W$ on the continuous torus by convolution with the uniform ball of radius $w/2$, then a smooth probability of the same radius, $w=10^{36}$. The smoothing $d_0$ has error $\le w$, slope $\le1$ and Hessian norm $\le6/w$ by area over volume. Weight gauge energies centered at $y$ at elapsed time $r$ by $b(y,r)=f((|d_0(y)-D_i|-r-2w)/w)$, with $f(z)=10z^3-15z^4+6z^5$ continued constantly from $[0,1]$. Then $|\nabla b|\le-\partial_r b$, $\|\nabla^2 b\|\le22/w^2$. Every crossing face has zero weight. The propagator $V_i(r)$ preserves the algebras on either side and the smooth core. In the interaction picture of the commuting Casimirs, smooth multipliers are bounded on each Sobolev space.

Since $D_k=\tau+c(\tau)$, $A_k=A$ lies outside $\mathcal W_k$. Working downwards, set $A_i=V_i(\Delta_i)^\dagger A_{i+1}V_i(\Delta_i)$, supported outside $\mathcal W_i$. To compare $A_0$ with $J$, telescope $\alpha_{t_i}(A_i)$ by differentiating $V_i(r)^\dagger\alpha_u(A_{i+1})V_i(r)$, $u=\Delta_i-r$. For $\|\psi\|=1$, the error on $G\psi$ is bounded by summing over deleted terms $D$ (including $1-b(y,r)$)
\[
\begin{aligned}
 &\int_0^{\Delta_i}\!dr\,\|[\alpha_{-u}(D),A_{i+1}]\phi\|,\\
 &\phi=e^{-iuH_a}V_i(r)e^{-it_iH_a}G\psi .
\end{aligned}
\]
First differentiate on smooth inputs with finite link Laplacian cutoffs on $A$ within its support. By Sec.~\ref{sec:matter-b} the total error from hops beyond $J_a=3\times10^{34}$ is at most
$10^{15}n^3 T\sum_{j>J_a}(1+j)^8 e^{-\sqrt{j/10^9}}<10^{-10000}$. Other terms lie within $J_a$ of their centers.

\paragraph{Propagation of gauge fluctuations.}
To control the fields reaching a deletion, shrink a ball at unit speed. The loss of weighted field energy at the surface must absorb any incoming flux. As in the layer test, retain links by midpoint and only faces with all four links retained. Thus a field equation inside the ball can involve an exterior plaquette, but never an exterior electric field. Suppose the column norms through $k_*$ are $\le B^k$, $B\ge.91\theta$, in a ball of radius $r_0$. After time $r\le V$ of either sign ($V=T$ or $U_0$), reduce the radius by $r+F(V)$, $F(V)=10^{15}\sqrt V$. We claim $1.01 B$ then suffices, with an extra factor $\sqrt2$ for cut evolution.

For displacement $y$ from the center, set $\eta=10^{-5}/\sqrt V$, $C=\eta+100/w$,
\[
 w_0=(1+e^{\eta(\sqrt{|y|^2+\eta^{-2}}+r-r_0+F(V)/2)})^{-1},
\]
and $w_1=w_0(1+b)/2$, with $b(y,r)=1$ for full evolution. In each product on the initial ball multiply each evolved field by $\sqrt{w_1}/(B e^{10^7 C^2 r})$ at its center. Write $S_k$ for the squared column norms, initially $\le1$. At one position in the product group the vectors by field $i$ there into $X_i$. Put $\zeta=-\partial_r\log w_1$. Apart from denominator growth the leading contribution there to $S_k'$ is
\[
\begin{aligned}
 -\sum_i\zeta_i\|X_i\|^2
 &\pm2\operatorname{Re}\sum_{p,\ell\in p}a_{p\ell}\langle X_p,D_{p\ell}X_\ell\rangle,\\
 a_{p\ell}&=b_\ell\sqrt{w_{1,p}/w_{1,\ell}}-
 b_p\sqrt{w_{1,\ell}/w_{1,p}} .
\end{aligned}
\]
Extend the $X_i$ by zero outside the ball. A bound on each incidence separately would lose the unit wave speed. To recover the antisymmetry of the curl, average the flux at each vertex over the eight outgoing octants. Use the local signed axes in each octant and express each electric field in the outgoing frame at the vertex, rotating and reversing its sign on a reversed link. Each face and link occurs once on average, each incidence half as often. For face $ij$ and link $i$, the half-step displacement gives $a_{pi}=\xi_j/2$ up to $1000C^2$ by first and second derivative bounds $2C,10C^2$ for $b,\log w_1$. Here $\xi=b\nabla\log w_1-\nabla b$ at the vertex satisfies $|\xi|\le b|\nabla\log w_0|+|\nabla b|/(1+b)\le\zeta$. Move $F_p$ in $X_p$ to the left, giving $Y_{ij}$ up to ordering errors. Gauge invariance of $|F_p|^2$ gives $D_{pi}^*Y_{ij}=-D_{pj}^*Y_{ij}$ in outgoing frames. Thus by isometry and the exterior product inequality the weight decay absorbs the doubled flux,
\[
 2\sum_{i<j}\|Y_{ij}\|\,\|\xi_j X_i-\xi_i X_j\|
 \le\zeta\left(\sum_{i<j}\|Y_{ij}\|^2+\sum_i\|X_i\|^2\right).
\]
Taylor errors and shifting $\zeta$ between centers contribute $<10^7 C^2 S_k$ per position, absorbed by denominator growth.

The source and ordering bounds apply with adjacent weight ratios below two. Exterior faces occur only at the rim, where $\sqrt{w_1}<h$. If $j\ge1$ derivatives act on $F_p$ as it moves left, we lose $j+1$ factors at cost $10^{82+8j}h^j/(.7\theta)^{j+1}$ by at most $2000n^3\,96^j$ index choices on one face. Cauchy--Schwarz now gives $S_k'\le10^{-54}\sum_l S_l$, hence $\sum S_l\le2(k_*+1)$ and $S_k\le1.001$ separately. On the smaller ball $w_0\ge.999$ and $10^7 C^2V<.002$, proving the claim.

We now fit the balls for the three evolutions in $\phi$ inside the tested layer. At deletion center $y$, $|d(y)-D_i|\le r+4w+J_a+2$. Its ball of radius $R_0=u+A_*+10^{36}$ lies in $\mathcal W_{i+1}$ since $D_{i+1}-D_i=\Delta_i+I$. Enlarging by $t_i+\Delta_i+3F(T)$ keeps it in the layer by $(i+1)I\ge2\Delta_i$, $D_*>4A_*+4F(T)$ and $D_i<2T$. Each ball fits a chart of radius $2T$ since $8T+20<n_b$. Fields in the $R_0$ ball commute with $A_{i+1}$ so the same bounds hold on $A_{i+1}\phi$. A fourth application with $V=U_0$ gives on either input $\xi$
\begin{equation}
 \|\mathbf W_k e^{i(u-v)H_a}\xi\|\le\beta^k,\qquad
 \beta=10^{-343},\qquad 0\le v\le u ,
 \label{eq:prop-four}
\end{equation}
on the ball of radius $v+A_*$, since $F(U_0)<10^{36}$ and $.91\theta\,1.01^4\sqrt2<\beta$.

\paragraph{Matter propagation at identity links.}
The leading matter evolution in a local gauge frame is $\alpha_s^0$, generated by the finite matter Hamiltonian at identity links with axial hops beyond $J_a$ omitted. We need its speed bound on the entire matter space since only the gauge fields pass a test. Let $\mathbb E_Y$ be normalized partial trace over the exterior of $Y$, retained factors first. For $C$ supported in a ball $Z$, $|s|\le U_0$ and $Y=Z[|s|+10^{36}]$, we need
\begin{equation}
 \|\alpha_s^0(C)-\mathbb E_Y\alpha_s^0(C)\|\le10^{-1600}\|C\|,
 \label{eq:prop-flat}
\end{equation}
also with spectator factors or rectangular matrices embedded off diagonal. In the smooth model $\mathrm R$ couples to $\mathrm L$ and $\mathrm L'$ at disjoint momenta. Restoring the smooth coarse profiles and $\mathrm R$--$\mathrm L'$ bond before local rotations and averaging costs $<e^{-10^6}$ per center by Secs.~\ref{sec:matter-b} and~\ref{sec:matter-c}, hence $<2n^3 U_0 e^{-10^6}$ in evolution. A common fine-endpoint contraction for all displacements keeps the bond in $|k|\le1.2$, where $\mathrm L$--$\mathrm R$ mixing vanishes. Let $\alpha_{\rm c}$ use the coarse quadratic terms, $\alpha_{\rm a}$ all terms independent of $\mathrm L$, and $\alpha_{\rm r}$ just their common $\mathrm R$ kinetic term. The resulting full smooth evolution $\alpha$ acts on $\mathrm L$ by $\alpha_{\rm c}$ and on fine fields and registers by $\alpha_{\rm a}$. On linear mirror fields
\[
 \alpha(\mathrm R)=\alpha_{\rm c}(\mathrm R)
    +\alpha_{\rm a}(\mathrm R)-\alpha_{\rm r}(\mathrm R).
\]
This identity holds on each momentum region and avoids sharply projecting a local probe.

\paragraph{Speed from the hopping terms.}
For $\alpha_{\rm c},\alpha_{\rm r}$ the momentum derivative of the one-particle Hamiltonian bounds the speed. Its squared norm before rescaling is at most
$\sum_i u_i^2(f'(k_i)^2+3d_s'(k_i)^2)$ in any unit direction $u$, by anticommutation and Cauchy--Schwarz. Now $f'^2+3d_s'^2\le1+P_0^2(c_f^2+3/16-2c_f)\le1$ with $c_f=1/\langle P_0^2\rangle\in[1,1.754]$. Rescaling preserves this bound by convex combination with the repeated $\mathrm L$ kinetic block.

To convert the speed bound to a spatial tail, truncate at $J_a$ and shift the Fourier contour by $\mu=10^{-30}$ along displacement $y$. The slope error is $<e^{-10^6}$. The quadratic term is Hermitian and the third derivative is $<10^{45}$ by summing $10^3 j^3 e^{\mu j-\sqrt{j/10^9}}$ with $\mu j\le10^{-8}\sqrt{j/10^9}$. This bounds the kernel by $\exp\{\mu(|s|-|y|)+|s|(10^{45}\mu^3+e^{-10^6})\}$. Beyond $|s|+10^{35}$ the absolute tail is below $10^{-10000}$ including shell factors and antiperiodic periodization.

\paragraph{How far the preparation spreads a density.}
The unitary preparing the paired vacuum runs over a parameter interval of length one. We need the spatial extent of a density after this rotation to count the other densities it can reach during physical evolution. For $\alpha_{\rm a}$ a radius-$H$ interaction reaches $O(H^3)$ centers at distances $O(H)$. The speed estimate $\sim\delta H^4$ fails at the full support radius $r_H$. Fix the active or inactive status (flag) of each register as defined in Sec.~\ref{sec:matter-a}. By normalized partial trace restrict the attenuated unitary approximation of Eq.~\eqref{eq:mat-attenuation} to the radius-$H_{\rm ang}$ ball. Denote the restricted density before symmetry averaging by $\widetilde h_j^{\rm loc}$. We show that
\begin{equation}
\begin{aligned}
 H_{\rm ang}&=1037000000,\qquad h_a=H_{\rm ang}+10,\\
 \|\widetilde h_j^{\rm loc}\|&\le a_*,\qquad a_*=236001\delta,\\
 \sum_{\rm all}\|\widetilde h_j-\widetilde h_j^{\rm loc}\|
 &<6967\cdot10^{-698}.
\end{aligned}
\label{eq:prop-halo}
\end{equation}
The first norm is for one copy and generation, the sum for all six at one center. Define $h_j^{\rm loc}$ by the same symmetry average as $h_j$, with $\widetilde h$ replaced by $\widetilde h^{\rm loc}$. Convexity preserves both bounds under averaging, and unitarity preserves them under gauge transport. The ten extra sites allow endpoint assignments. The remainder and the dependence on flags retain radius $r_H$ in maximum norm.

Before rotation keep the $\mathrm R$ kinetic term to axial cutoff $51\cdot10^6$ and bonds to $8.6\cdot10^6$ coarse spacings from their fine end. Keep fine hopping through Euclidean distance $A=34.5\cdot10^6$ on the fine grid. All bare terms lie within $89\cdot10^6$ sites. Only the fine fields and registers spread in the preparation. In particular, the coarse end of each bond stays put by Sec.~\ref{sec:matter-e}. Treating the coarse modes as spectators leaves input radius $A/19+3<1.82\cdot10^6$ for propagation.

For these three cutoffs the order-$p$ derivative is bounded by $10^{40}(Cp^2)^p$ with $(p,C)=(1200,5),(1180,.88),(970,5)$ respectively. For fine hopping integrate by parts along the unit vector parallel to the Fourier displacement. The same argument bounds apply in every direction since the fine switches are radial. In the following pairs use the first entry for kinetic terms on either grid and the second for bonds. Let $d$ be the smaller real step argument. For $0<d\le.05$ its continuation $u$ satisfies $\operatorname{Re}(1/u)\ge h_1/d$ on a disk of radius $\min(rd,1/400)$, using $(r,h_1)=(.05,.58),(.30,.52)$ and argument changes $14|z|+34|z|^2,3|z|+1.25|z|^2$. The denominator exceeds $.1$ in modulus. Apply Cauchy's bound with $120e^{-h_1/d}$ for departure from the plateau, radii $10^{-4},1/2500$ elsewhere. Maximizing $d^{-p}e^{-h_1/d}$ gives the bound since $1/(rh_1e^2)<C$. For the two coarse cutoffs $A'$ use $10^{143}(A'+2)^4(A'+3)^8 7^{-p}<10^{-760}$ for the first moment of the tail in units of $\delta$. For fine hopping count at most $100r^2$ displacements with length in $[r,r+1)$ by enclosing unit cells, and fewer than $10^9$ entries per displacement including adjoints. The first moment in the same units is at most
\[
 200\cdot10^{49}A^3\left(1+\frac A{p-4}\right)
 \left(\frac{5p^2}A\right)^p<10^{-760}.
\]

\paragraph{Short steps in the preparation.}
We first bound how far a single term in the generator of the preparation reaches. Its increments on successive cubes will then bound how far a density can spread in one unit of preparation time. Freeze exterior orientations and trim fermion indices on these cubes, using the smooth matrix and sample errors of Sec.~\ref{sec:matter-d}. Keep the diagonal mask $B$ of physical rows (including flags and center deletions) fixed. For angular insertion $Y$ put $Q(Y)=\int RYR\,d\omega/(2\pi)$ with $R=(\mathcal A+i\omega)^{-1}$. Since $\{Q,S\}=0$, $[Q,P]=QS$ for $S=2P-1$. With cube projection $D$ the transport before skew projection is $BDQ(Y)SD$. Summing at full radius restores the retained rows without moving $B$ through a resolvent.

Bound increments per center by $f_i$ at radii $i=1,\ldots,20$, then $22,24,25,26,28,30,31,32$, $34,36,37,38,40,42,44$. The phase contributes through 42 (include a positive allowance at 44) and acts alone on the middle half. Each difference requires a distant endpoint or a resolvent reaching a changed orientation. Sum squared column norms on either side of $Y$ before Cauchy--Schwarz, using Eq.~\eqref{eq:mat-chord} and
$R^{(p)}/p!=-\sum_{l=1}^p R(\mathcal A^{(l)}/l!) R^{(p-l)}/(p-l)!$.

At fine offset $y$ we need an upper bound $R_y$ on the rate of change of the interpolated pairing field. In Sec.~\ref{sec:matter-c} the fractions of the spatial interpolation interval assigned to ranks $i=0,1,2,3$ give weights $w_i$. On the path from the uniform reference to the final configuration only one rank moves at a time. Divide each rank's motion in each outer quarter into 256 equal intervals. For rank weights $w_i$, moving rank $j$ and fractional progress $t$, put $z=w_j$, $k=t^2+(1-t)^2$. In the first quarter let $L=\sum_{i<j}w_i$ and
\[
\begin{aligned}
 G&=L^2+\sum_{i\ge j} w_i^2+2Lz(1-t)/\sqrt k,\\
 A&=Lt/\sqrt k,\qquad b=zt/(1-t).
\end{aligned}
\]
For the last quarter take $G=\sum_i w_i^2$, $A=b=0$. Use
\[
 R_y=\frac{16z}k\sqrt{\max_{0\le u\le1/G}
 \left\{u-\left[Au-\frac{1-Gu}{2b}\right]_+^2\right\}} .
\]
Drop the subtraction at $b=0$. If the total weight $\sum_{i>j} w_i$ above the moving rank vanishes, subtract $(Au)^2$ instead. Take interval minima for $k,G,A,b$. Indeed the moving $v_D$ has speed $16r/k$, $r\le1$. Let $e$ be its unit tangent, $P_*$ the mean before final normalization and $C$ the higher ranks' contribution to $e\cdot P_*$. In the first quarter nested pole cosines multiply along a chain, including across orthogonal fallbacks. Differentiation gives $C\ge0$, $|P_*|^2\ge G+2bC$, $-e\cdot P_*\ge rA-C$. Projecting the tangent perpendicular to $P_*$ gives the bound with $u=r^2/|P_*|^2$.

To approximate transport inside a cube of radius $r$ we need one choice of columns that works for every completion of the pairing field outside the cube. We estimate the spread of the possible columns by their variance under arbitrary mixtures of these completions. Regard $v=R X_y$ as points in a real Hilbert space, with $X_y$ injecting the 64 particle--hole coordinates of $\mathrm R'$ at $y$. For any probability on assignments let $H$ denote the direct sum of their matrices and $E$ averaging. At exterior excess $d=1,\ldots,4$ in fine steps the fixed inward contribution to the interpolated field has length at least $(1-4d/19)/\sqrt3$. The remainder has length at most $4d/19$ and nonnegative projection on it. Thus the orientations fit a ball of squared radius $c_d^2=48d^2/[48d^2+(19-4d)^2]$. Take $c=0$ where fixed and 1 farther out. Since the varying onsite part equals a common center plus $cZ$ for a contraction $Z$,
$(1-E)v=R[E,H]v=R[E,Z]cv$ with $\|[E,Z]\|\le1$ by its two off-diagonal blocks.

Index a step by its outer radius $j$, with projection $D$ at the preceding radius $r$. Use offset and frequency bounds $p_y,T_j$ derived below. Uniformly in the probability,
\[
\begin{aligned}
 \|v\|_2^2&\le64p_y,\\
 \operatorname{Var}(Dv)+\max_{\rm exterior}\|(1-D)v\|_2^2&\le64p_y T_j^2.
\end{aligned}
\]
Use the squared norm
$\int\sum_y (R_y/T)\|v\|_2^2\,d\omega/(128\pi)$ on moving offsets. Here $T$ is a positive weight depending on offset and frequency, constant in frequency on each panel used for the bounds below. The smallest enclosing ball of truncated columns is centered at a convex combination of contact points. Its squared radius is their variance. By orthogonality this center lies within $b_j$ of all full columns, where
$b_j^2=\int\sum_y R_y p_y T_j^2/T\,d\omega/(2\pi)$.

Use $T=T_4$ for steps ending at $2,\ldots,7,9,11$, then $T=T_{22}$ at $13,15,17,19,22,25,28,31,34,37,40,44$. Within a group project the old center onto the new support intersected with all radius-$b_k$ balls about remaining columns at step $k$. Squared displacement is $\le b_j^2-b_k^2$, else a short step back remains feasible by the squared norm identity. The projection lies in the convex hull of the old center and new truncated columns since projection onto this hull only shortens distances. At a group end start afresh and charge $b_j^2$, as also for the longer steps with $T=T_j$. Use identical mixture weights for $DR$ and $DSR$, independent of frequency and offset. The mixed identity below then holds pairwise.

\emph{Resolvent columns at short distances.}
The two factors in the estimate of the variance play different roles. We first bound the total squared norm by $p_y$, then use $T_j$ to control the tail and the response to exterior changes. From here on in the column estimates divide squared Hilbert--Schmidt norms by 64. At $\tau=\omega^2$ put $H=\mathcal A_{\rm var}$, $F=(H^2+\tau)^{-1}X_y$, $P_y=\langle X_y,F\rangle=\|v\|^2$. Block elimination gives $F_{\mathrm L^{\prime}}=-\kappa T_0 F_{\mathrm R^{\prime}}$ with $T_0$ the onsite $T$ of Sec.~\ref{sec:matter-c}, $b_{\rm w}=zp^2$, $\kappa=b_{\rm w}/(|s_{\rm w}|^2+b_{\rm w}^2+\tau)$ (zero for $b_{\rm w}=0$). Since $T_0X_y$ has uniform Fourier mass and $-P_y'=\|F\|^2$, Cauchy--Schwarz twice gives
\[
\begin{aligned}
 P_y^2&\le -P_y'\,\overline{(1+\kappa^2)^{-1}},\\
 \overline{\kappa^2/(1+\kappa^2)}
 &\ge\overline{b_{\rm w}}^2/\overline{(p^2+\tau)^2+p^4}.
\end{aligned}
\]
The momentum means below give $\overline{p^2}<.862$, $\overline{p^4}<.771$, $\overline{b_{\rm w}}>.861-.231(.112)^2>.857$. Thus $(1/P_y)'\ge1+.857^2/(\tau+.90)^2$. Given $P_y(0)\le1+B_y$, use
\[
 p_y=\big[(1+B_y)^{-1}+\tau+.816\tau/(\tau+.90)\big]^{-1}.
\]

At radius one use this bound on both columns. Writing $\sigma=(1+B_y)^{-1}$, partial fractions give
\[
 d_y=\int p_y\,\frac{d\omega}{\pi}
 =\frac{1+\sqrt{.90/\sigma}}{\sqrt{(\sqrt\sigma+\sqrt{.90})^2+.816}}\ge .75 ,
\]
where the minimum is at $B_y=0$. The trace norm costs $32\sum_y R_y d_y$ before the factor $1/4$ for the quadratic lift.

Retain the fourth moment in Eq.~\eqref{eq:mat-site-inv}. With $j,q$ bounding the site traces of $\mathcal J^2,\mathcal J^4$, $a=.740$, $v_1=.010996$, sum the even powers from order four to obtain
\[
\begin{aligned}
 r_y&=j+q(3-a^2)/(1-a^2)^2,\\
 B_y&=j+\frac q{1-a^2}+\frac{v_1(.112+\sqrt{r_y})^2}{1-v_1/(1-a)}+10^{-6}.
\end{aligned}
\]
Here $r_y$ bounds the site trace of $[(1+\mathcal J)^{-1}-1]^2$. Take the smaller of available site bounds. For $j$ use Wilson coefficients on $144^3$ points through $|h|\le9$ (strip error $10^{-10}$ per component). Bound half chords by $d_h$ using both cosine tests and recursively splitting at rounded midpoints through $|h|^2\le19$, then by one. For $q$ group ordered pairs $h,k$ by endpoint $h+k$. Their Fourier coefficients $(a_1,i b_1),(a_2,i b_2)$ give seven orthogonal spin and particle--hole channels
\[
 u=(a_1a_2-b_1\cdot b_2,b_1\times b_2,a_1 b_2-a_2 b_1).
\]
To see why these channels remain orthogonal when we sum paths, write $x,z,y$ for the initial, intermediate and final sites and $T_x$ for the pairing matrix $T_0$ at $x$. In the last three channels use $(T_z-T_x)T_z=-T_x(T_z-T_x)$. Thus the extra matrix is fixed at the endpoint. Spin trace and particle--hole parity separate the channels, leaving a common matrix $(T_z-T_x)(T_y-T_z)/4$ per path. For positive pair weights $l$ the endpoint contributes at most
$\|N\|\sum l\,d_{-h}(y+h)^2d_k(y+h)^2$, $N=\sum uu^t/l$
by Cauchy--Schwarz. For each endpoint choose the trial giving the least mean over the $19^3$ offsets. The choice of weights affects only the sharpness of Cauchy--Schwarz. For $h,k\ne0$ divide $\sqrt{u^tDu}$ or $\sqrt{\mu_h\mu_k}$ by the rms product of half-chord bounds to get $l$. Try $D=\operatorname{diag}(1,t,\ldots,t)$ for $t=.01,.12,.5,2,10,100$, also 14 iterations from $D=I$ updating $D\gets NDN/\operatorname{Tr}(NDN)+10^{-8}I$. Average bounds over signed permutations. To the square root of the endpoint sum add
$.000154582(a+1.415\sum_{h\ne0}\sqrt{\mu_h}d_h)$
for the two omitted Fourier tails by Parseval. Checks on the maxima of $j,q,B_y$ over 220 offsets are $.043042,.010596,.069621$.

Projection onto $\mathrm R'$ also improves Eq.~\eqref{eq:mat-project} at nonzero frequency. Put $Y=p^2$, $r_0=|s_{\rm w}|^2+b_{\rm w}^2$, $V=Y-r_0$, $\Phi(B)=T_0 B T_0^\dagger$ and $\Omega=Y-b_{\rm w}^2/(r_0+\tau)$. As for $\kappa$, set the quotient to zero where $b_{\rm w}=0$. The Schur complement on $\mathrm R'$ is
\[
 K=1+\tau+\mathcal J-V+\Phi(\Omega).
\]
For $0\le z\le1$, $b_{\rm w}^2\le Y r_0$ and $r_0\le Y$, so $\Omega\ge \tau Y/(Y+\tau)$. To improve the resolvent bound away from $\omega=0$, split $\mathcal J$ into $Y-\Phi(Y)$ and the spin commutator. Retain $1-\lambda$ of $1+\mathcal J\ge1-.721$. In the remainder absorb the spin commutator against $\lambda(Y+h)$, at cost $\lambda\Phi(Y(1-Y)/(Y+h))$. Thus $K\ge b^{-2}$ with
\[
\begin{aligned}
 b^{-2}&=.5176^2+\tau+\lambda(.721-h)\\
 &\quad-\max_{0\le x\le1}
 \left[\frac{\lambda(1+h)x}{x+h}-\frac{\tau x}{x+\tau}\right].
\end{aligned}
\]
Maximize over $0\le\lambda\le1$, $h>0$, taking limits at zero.

We now convert the momentum derivatives into the two spatial tails in $T_j$. Take the Fourier origin at $y$. Write $R^{(n)}$ for the $n$th axial twist derivative. Let $V_n,J_n$ bound $R^{(n)}X_y/n!$ in units $\sqrt{p_y}$, respectively on all outputs and on $\mathrm R'$ alone, uniformly in axial twist. Set $V_0=J_0=1$, $c_5=1$ and $L_n(s)=n!(1900/(1899s))^n$. Assign each exterior site to one axis witnessing the excess. For each of the three axes let $i$ be the absolute fine-grid offset of $y$ from the center along that axis. On each axis add to $T_j^2$, with $s=19r-i$,
\[
 \big[\min_n L_n(s+10)V_n\big]^2+
 b^2\big[\min_n\max_{1\le d\le5}c_d L_n(s+d)J_n\big]^2 .
\]
The first term bounds the omitted tail and the second the variance from exterior changes. Use $0\le n\le45$ and 128 equal panels in $\arctan(|\omega|/.5176)$, subdividing further for the site estimates.

Repeat the square completion after Eq.~\eqref{eq:mat-project} with $.499,.290$ replacing $.5176,.249$, adding $(1-p^2)\eta/Q$ to $d$ from the retained positive term. Use the smaller of the two lower weights for $w$ where both sectors occur and $.290$ on the remaining $\mathrm R^{\prime}$ modes. The low-momentum $\mathrm L^{\prime}$ spectator drops out of a full column with a paired endpoint. Keep it between arbitrary masks. For the derivatives in Eq.~\eqref{eq:mat-jets} use
\[
 \begin{aligned}
 h_{1:5}&=(.886,4.427,40.813,575.251,10829.543),\\
 B_{1:5}&=(3.056,15.378,141.022,1983.625,37364.463),\\
 M_n(l)&=\|H_n(l)\|/\min(h_n,B_n w(l))\le1 .
 \end{aligned}
\]
With $v=RX_y$, differentiate $(H+i\omega)v=X_y$. Use $u_n=(B_n^{-2}+\omega^2/h_n^2)^{-1/2}$ for $V_n$ and $u_n=bh_n$ for $J_n$. The direct term $-R H_n v$ costs $u_n\chi_n$, $\chi_n=\|M_n v\|/\sqrt{p_y}$, by $H^2\ge w^2$. The remaining terms each involve a lower derivative of $v$. Those of orders $k<n$, $k\le5$ together cost $\sqrt{(\sum a_k)\max_l\sum a_k M_k(l)^2}$ with $a_k=u_k V_{n-k}$, by Cauchy--Schwarz against the same adjoint resolvent column. Add $a_k\max_l M_k$ for each higher order.

For the direct term in $J_n$, $n\ge2$, both columns obey the homogeneous left equation. The left to right norm ratio is $\zeta=b_{\rm w}/\sqrt{|s_{\rm w}|^2+\tau}$ on the switch. Scalar mixing thus costs a factor $2\zeta/(1+\zeta^2)\le\xi$, where $\xi=2u\sqrt{u(1-u)+\tau}/(u+\tau)$, $u=.231$. If $k_n$ bounds half the normalized derivative of the unit Wilson vector, also allow $b(k_n+\xi h_n\chi_n)$, paying $k_n$ for spin and for either plateau.

For $n=3,4,5$ bound $M_n^2$ by $q_{ik}$ on the $.001$ switch intervals of Eq.~\eqref{eq:mat-jets} (group the outer hundredths), subdividing $|l_\parallel|/r_i$ ($r_i$ the shell's outer radius) into 48 equal bins from $k=0$. Take $f=\max_i q_{i0}$ raised to at least the squared plateau allowance $.031^2,.014^2,.003^2$ respectively. Set $Z^2=(M_n^2-f)_+$, $m_i^2=\max_{k>0}(q_{ik}-f)_+(48/k)^2$. Sum positive excesses against normalized bin volumes for $U\ge\overline{Z^2}$, padding boundaries by $10^{-15}$. Put $W=\sum_i m_i^2\Delta|l|_i/\pi$. Checks on $(f,W,U)$ are $(.00631,.017314,.000331)$, $(.00137,.011651,.000182)$, $(.000283,.008547,.000112)$ as upper bounds.

The largest derivatives are confined to a shell. To bound the fraction of a column in that shell we compare $v$ to a vector of known momentum density and unit overlap with it. In $(\mathrm R^{\prime},\mathrm L^{\prime})$ order put $t=|s_{\rm w}|^2+\omega^2$ and
\[
 \begin{aligned}
 D_{\rm col}&=(H-i\omega)(X_y,-b_{\rm w}(t+b_{\rm w}^2)^{-1}T_0 X_y),\\
 \langle D_{\rm col},v\rangle&=1
 \end{aligned}
\]
with zero second input wherever $z=0$. Take the normalized trace over incident columns and average over the momentum mesh in this inner product. Include all shifts with their weights before applying Cauchy--Schwarz. The squared density of $D_{\rm col}$ is $d=1+r_0+\tau-b_{\rm w}^2/(r_0+\tau)$. Set $S=\bar d-1/P_y$. Applying weights $1-\gamma M_n^2$ to $v$ gives, for $0<\gamma<1$,
\[
 \gamma\chi_n^2\le 1-\left[1+p_y\left(
 S+\overline{\frac{d\,\gamma M_n^2}{1-\gamma M_n^2}}
 \right)\right]^{-1}.
\]
Indeed weighted Cauchy--Schwarz gives
\[
 1\le\left(\bar d+\overline{\frac{d\,\gamma M_n^2}{1-\gamma M_n^2}}\right)
 (P_y-\gamma p_y\chi_n^2).
\]
Divide the second factor by $P_y$ and use $P_y\le p_y$. Minimize over $\gamma$, using the same switch cells and enclosing the plateau integrals by interval subdivision. In each cell combine equal powers of $l_\parallel/r_i$ in $Y z_n+Y_1z_{n-1}$ before taking absolute values, with subscripts denoting Taylor coefficients. Retain $|s_{{\rm w},1}|^2+Y_1^2\le1/(4|D_w|^2)$. For $k_n$ and on the plateaus expand the real Wilson vector $D_w=|D_w|U_w$. Use $|D_w|'=U_w\cdot D_w'$ for the radial series, tangential projection for the next coefficient of $U_w$ and $|U_w|^2=1$ for its parallel part. In particular $|D_w|\,|U_w^{(n)}|$ costs $1,2.155,15$ for $n=1,2,3$ since $\sqrt{4x(1-x)+(1-x)^2}\le2/\sqrt3$ for $x=(|D_w|')^2$.

The subtraction in $S$ matters most at low frequency. Initially $S\le1-\sigma+.000601$ by averaging $r_0-b_{\rm w}^2/r_0$. The reciprocal derivative bound gives $S'\le\overline{(\kappa^2-c)^2/(1+\kappa^2)}$ for any $c$. Integrate in $\tau/(\tau+.861)$ with $c=[.861/(\tau+.861)]^2$.
For two further bounds write $\langle B\rangle=\langle X_y,BX_y\rangle$. Then $S=\langle K\rangle-1/\langle K^{-1}\rangle$ is subadditive in $K$ since the reciprocal minimizes the quadratic form at unit overlap with $X_y$. Equivalently $S=\min_c\langle (K-c)^2/K\rangle$. Set $a_0=.740$, $\nu=.010996$, $u_L=L^2-a_0^2$,
\[
 j_L=j+q/u_L,\quad
 r_L=\big[j+q(3L^2-a_0^2)/u_L^2\big]/L^2 .
\]
Split off $\Phi(\Omega+\theta\tau)$, $0<\theta<1$. Its contribution is bounded by $\overline{(\Omega-c)^2/(\Omega+\theta\tau)}$ for any $c$. For the remainder $L+\mathcal J-V$, $L=1+(1-\theta)\tau$, the same even moments as for $B_y$ give $L B/(L^2+B)$ with
\[
 B=j_L+L\nu(.112+\sqrt{r_L})^2/[1-\nu/(L-a_0)] .
\]

Alternatively set $L=1+\tau-\nu$, $\alpha=.861$, $c=\alpha\tau/(\alpha+\tau)$, $e=\tau^2/(\alpha+\tau)^2$, $Z_*=\Phi(\Omega)-V-c$. Bound the inverse in the quadratic form centered at $1+\tau+c$ by $(L+\mathcal J)^{-1}$. With $\mathcal V_0=\langle Z_*^2\rangle$, $\mathcal V_1=\overline{[\Omega+V-c-e(Y-\alpha)]^2}$ this gives
\[
 S\le\frac{\mathcal V_0}{L-a_0}+\frac{j_L}{L}
 +\frac{2\sqrt{q\mathcal V_0(L^2+a_0^2)}}{L u_L}+\frac{\mathcal V_1}{eL}.
\]
Indeed the spin commutator changes particle--hole grade. For $D=Y-\Phi(Y)$, $\operatorname{Re}\langle DY\rangle=\langle D^2\rangle/2$, so $2\operatorname{Re}\langle\mathcal J Z_*\rangle=-2\operatorname{Re}\langle D(\Omega+V)\rangle\le\mathcal V_1/e$ by completing the square. Cauchy--Schwarz on the remaining mixed term with $\mathcal J^2/(L+\mathcal J)$ gives the radical. For either variance take the rms of the scalar expression omitting $V$ and add $.112\nu$ before squaring. Use the smallest applicable bound.

We can also limit the concentration of $v$ in a thin shell by its first derivative along the twist axis. Interpolate right components of $v,D_{\rm col}/\bar d$ linearly on each axial momentum circle as $F,B_*$. For $a\ge1$ set $G=a^2(a^2-\partial^2)^{-1}B_*$, $A=F-G$. Integration by parts gives
\[
 \begin{aligned}
 E&=\|A'\|^2+a^2\|A\|^2\\
 &\le p_yJ_1^2+a^2(P_y-\|D_{\rm col}\|^{-2})\\
 &\quad-\|G'\|^2-a^2\|G-B_*\|^2 .
 \end{aligned}
\]
Indeed a mesh shift integrates the first twist derivative. Since $\|D_{\rm col}\|^2\ge1+\omega^2$ and its right density is $\le1.25+\omega^2$, the positive kernel preserves $\|G\|^2\le1.25p_y$ pointwise. Evaluate $A$ at $\pm x$ using the two-point Gram eigenvalue $K_a(0)+K_a(2x)$ of $(a^2-\partial^2)^{-1}$ with circle mass one. Since $Z\le m_i C$, $C=|x|/|l|$, changing variables $d|l|=C\,d|x|$ gives
\[
 \begin{aligned}
 L&=\frac{E}{2p_y}\max C[K_a(0)+K_a(2x)],\\
 \|M_n v\|^2/p_y&\le f\\ &\quad+
 \big[10^{-6}+\sqrt{1.31}
 (\sqrt{WL}+\sqrt{1.25U})\big]^2 .
 \end{aligned}
\]
Maximize on the padded switch. The allowance $10^{-6}$ covers mesh spacings below $10^{-21}$ for $m_i\le2$, $E\le16p_y$ by integrating $A'$. The homogeneous left equation gives the squared factor $1.31$ since $b_{\rm w}^2/t\le.231/.769$.

Optimize $a$ using $(P_y-1/\bar d)/p_y\le p_y S/(1+p_y S)$. The two subtractions together are at least
\[
 \frac{a^2}{(1+a^2)\bar d^2}
 \left[.03375+.01324\left(\frac{.231}{.231+\tau}\right)^2
 +\frac{.00312a^2}{4+a^2}\right].
\]
Indeed Fourier mode $m$ costs $a^2m^2/(a^2+m^2)$ on $B_*$. Removing the axial mean leaves squared masses $>.03376,.01341$ for $s_{\rm w},Y$ and removing also $m=\pm1$ leaves $>.00105$ for spin. Sum on $96^3$ midpoints, expanding $1/|D_w|$ in Legendre polynomials of $(13-|D_w|^2)/12$ through 44 with coefficients $(2/3)^j/3$. The tail is below $1.3\cdot10^{-8}$ and the polynomial products integrate exactly. For the scalar $b_{\rm w}^2/(r_0+\tau)$ compare pairs on each line. If the larger $Y\ge.231$ its difference is at least $.231/(.231+\tau)$ times the difference in $Y$. Pairs with both smaller cost $<.00016$ in variance since then $|l|<1.02$.

As a check, for $6<200 B_y\le7$ the first frequency panel gives $\chi_{3,4,5}\le(.139357,.099212,.079409)$.
For orders $6$ through $45$ repeat Sec.~\ref{sec:angular-checks} with switch widths $.0005$, end widths $.005$, midpoint degree 64 and remainder order 65. On the ends use $4(200)^n10^{-43}$ by the same disk estimate. Through order 11 retain the coarser mesh bounds for $h_n,B_n$ with weights from $.455,.260$. Thereafter maximize the unsigned convolution bound before and after division by $w$, using $.164$ below switch argument $.91$ and $.290$ above. Include $1000 k_n$ on the plateaus.

Retaining signs now improves both the internal and incident terms. For each axial switch coefficient of order $n$, replace successive terms by the increases in the running maximum absolute partial sum times $C^{2k-n}$. Summation by parts bounds the coefficient by this positive polynomial. Convolve with the bounds for $p^2$ to obtain $P(C)$. Combine in quadrature with the spin bound and divide by $\min(h_n,w B_n)$ to obtain $Q(C)$. The incident estimate becomes
\[
 \chi_n\le\max Q(0)+10^{-6}
 +\sqrt{1.31}\big(\sqrt{WL}+\sqrt{1.25U}\big).
\]
Include the plateau bound in the constant. Use $m_i=Q_i(1)$ for $W$ since $Q_i(C)\le Q_i(0)+C Q_i(1)$. For $U$ integrate $Q_i^2$ over shells, using $P(C)^2\le P(1)P(C^2)$ and $C$ uniform on $[0,1]$.

\emph{Localizing the phase.}
The scalar part of the preparation is a Berry phase. We must localize its two curvature insertions without losing the cancellations in their trace. Let $f$ be a real product of three axial profiles whose coarse translates satisfy $\sum_j f(y-19j)^2=1$ in fine-grid coordinates. Average the two choices of insertion receiving $f^2$. Use even axial factors on $|j|\le37$ fine steps, normalized in squared sum per residue modulo 19. At insertions $y,z$ write the average as $f(y)f(z)+[f(y)-f(z)]^2/2$. The second term gives a commutator on each intervening chain, $[f,R]=R[\mathcal A,f]R$. We first estimate the product term, keeping $B$ in the trace.

In the varying block $.164\le|\lambda|,|\nu|\le1.71$ by Sec.~\ref{sec:matter-d}. For a Hermitian tangent $Y$ including $f$, take moments with probabilities $|Y_{\lambda\nu}|^2/\operatorname{Tr}Y^2$. Besides single inverse moments we use
\[
 \begin{aligned}
 &\left\langle\lambda\nu[(\lambda^2+\nu^2)/2-1.7]
 +(\lambda^2+\nu^2)^2/4\right\rangle
 \\ &\qquad\le1.7+.090760+1.5(.770607)+.019 .
\end{aligned}
\]
Indeed $\langle\lambda^j\nu^l\rangle=\operatorname{Tr}(Y\mathcal A^jY\mathcal A^l)/\operatorname{Tr}Y^2$. Set $y=p_w^2$, $t=|s_{\rm w}|^2+z^2y^2$. Inserting the two blocks cancels both squared and mixed kinetic-pairing anticommutators in this combination. Cauchy--Schwarz leaves $1.7+\overline{|s_{\rm w}|^2}+1.5\overline{y^2}+\sqrt{\overline{|s_{\rm w}|^2}\,\overline{|s_{\rm w}|^2(t-.7)^2}}$. For the momentum means use $96^3$ midpoints with strip width $.2$ (error $\le132/(e^{19.2}-1)$ for the unswitched polynomials), and $0\le y-t\le.010996$, $\overline{y-t}\le.0000652$ by radial shells of width $.001$ through $.9$.

To separate like and opposite signs write $a=\lambda$, $b=\nu$, $u=\mathbf1_{ab<0}/|a-b|$ (zero for like signs), $v=\operatorname{sgn}(a)u$. The projector derivative and its product with the spectral sign have these multipliers up to overall signs. A row restriction need not commute with the spectral projector. Write the row mask as $B=(1+J)/2$, $\|J\|\le1$. We subtract polynomials so that the Clifford trace of Sec.~\ref{sec:matter-d} removes all terms below degree 17. In the identity part subtract an odd antisymmetric polynomial $p$ of degree 17 from $uv$. For $J$ approximate $u,v$ by even symmetric $p_i$ and odd antisymmetric $q_i$ of degrees $2i-2,2i-1$, $1\le i\le9$, $p_0=q_0=0$. Use increasing weights
$w=(.06,.098,.154,.275,.62,1.27,2.38,4.97,9.9,17)$,
$w'_j=1/w_{9-j}$ and $K_{ij}=\Delta_i\Delta_j\min(1,w_i w'_j)$ with backward differences from zero. Form
\[
 R_i=\sqrt{\Delta w_i}(u-p_i),\qquad
 Z_i=\sum_j K_{ij}(v-q_j)/\sqrt{\Delta w_i}.
\]
In the pairing with $J$ on the right the linear subtractions cancel since both the row sums and column sums of $K$ are $(1,0,\ldots,0)$. As $K_{ij}=0$ for $i+j>10$, only degree 17 survives the Clifford trace cancellation of Sec.~\ref{sec:matter-d}. It applies also to the site mask since it acts trivially on flavors and particle-hole indices. Keep cyclic order $Y_1\mathcal A^kY_2\mathcal A^lJ\mathcal A^m$, including $Y_2JY_1$ across the cut for $k=17$.

Apply Cauchy--Schwarz in the metric $M(a)$ with eigenvalues $.28/a^2,a^2/.28$ along the zeroth axis and $(0,\sqrt{\Delta w_1},\ldots,\sqrt{\Delta w_9})$, one elsewhere. This uses only the left spectral variable so the right mask remains contractive. Write $\mathsf s$ for symmetrization in $a,b$, $D_c(a)=a^{-2}-1+c(a^2-1.861)$ and $P_4$ for the moment polynomial above. The pointwise test is
\[
 \tfrac12|uv-p|+\tfrac14\mathsf s(R^TM R+Z^TM^{-1}Z)
 \le10^{-12}\sum_{i=0}^{19} z_i m_i .
\]
Use in order $1$, $\mathsf s a^{-2}$, $-1/(ab)$, $\pm\mathsf s a^2$, $\pm ab$, $\pm\mathsf s a^4$, $\pm a^2b^2$, $\mathsf s a^{-4}$, $(ab)^{-2}$, then $D_c(a)D_c(b)$ for $c=0,.25,.65,1,1.5$, $\mathsf s(a^{-4}-6a^{-2}+4)$ and $P_4$. The respective $z_i$ are
{\small 62576838557, 203251938, 12401, 1408483, 61295911426, 551, 380397796, 9708396726, 5325, 16354, 933, 9155, 3443217577, 2195064927, 375898137, 331128426, 7333892343, 1192433870, 7454588359, 3491799433.}

Here are the coefficients for checking the inequality. For a polynomial of degree $n$, read the integers in lexicographic order of $(i,j)$ with $0\le j\le i$, $i+j\le n$ and $i+j\equiv n\pmod 2$. Multiply each by $10^{-12}[T_i(a/2)T_j(b/2)+(-1)^n T_j(a/2)T_i(b/2)]$ and sum, with $T_i(\cos x)=\cos(ix)$. Include both terms even at $i=j$.

\begingroup
\fontsize{7.5}{8.4}\selectfont\ttfamily\raggedright\interlinepenalty=10000
\setlength{\parskip}{1pt}
\noindent\hangindent=2.4em\hangafter=1 \makebox[2.4em][l]{p}2611235942667 -906955414877 3141499387291 2790563427496 1068991434910 -536745943759 3013966519787 2687992814446 1015781580999 1605504371328 210803602466 -179570872088 2093156315232 2070309370736 703333456269 210207891621 1248521191736 322659641294 -17173130854 -32152740152 1376936290877 1156511008474 444206376411 99019110634 32063186386 756513760831 202722955759 34344718424 -3248096896 663438517991 576172201971 143147395586 38245513636 347889045749 81188693593 4544500706 313138880233 180332580852 50490791475 117917513137 19825075230 90284925226 58023792767 30042927842 28572631080\par
\noindent\hangindent=2.4em\hangafter=1 \makebox[2.4em][l]{p1}136688539152\par
\noindent\hangindent=2.4em\hangafter=1 \makebox[2.4em][l]{p2}15323390810 -362682626864 -323919095710\par
\noindent\hangindent=2.4em\hangafter=1 \makebox[2.4em][l]{p3}202823751995 55114379676 50434644136 141869033289 331080269744 155390743029\par
\noindent\hangindent=2.4em\hangafter=1 \makebox[2.4em][l]{p4}10196681500 -389309351836 -414399970182 -79496626388 -175406274785 -119181511320 -92596333938 -185430523229 -193758520640 -116356329336\par
\noindent\hangindent=2.4em\hangafter=1 \makebox[2.4em][l]{p5}358868466803 374850179879 416650415923 290949149697 738883343831 114001092810 447285521469 201789983656 86301323227 233634165509 172717624528 133051147011 126458796467 152345352107 100662737201\par
\noindent\hangindent=2.4em\hangafter=1 \makebox[2.4em][l]{p6}-361388169275 -1188432725362 -1311961814949 -401019063723 -1163912052649 -373671898361 -724299203516 -554207285323 -90276784815 -799099812952 -251289121852 -68489174663 -540397845009 -188176716312 -101874183774 -283010742911 -136226672954 -196235915338 -91102120516 -137810562223 -108365585804\par
\noindent\hangindent=2.4em\hangafter=1 \makebox[2.4em][l]{p7}1080720432415 2038048075580 2119808249877 969894966676 2881065570467 702761644283 1728238462883 1058643380884 331309716956 1532513087203 786907638791 126379421891 963155399005 575902776537 209693523119 43557466910 892663412403 271355861276 110055090193 588852235647 200969364624 92006033412 317597613445 113851030390 211803968798 74502457866 129232433683 90754058133\par
\noindent\hangindent=2.4em\hangafter=1 \makebox[2.4em][l]{p8}-1449582435775 -4941875760701 -4270127553657 -2163172843667 -5795745470533 -1533029636334 -2985855340759 -3034997237801 -899915820927 -3830202843468 -1500233835677 -347828155901 -1931983471497 -1472162641434 -901479121765 -145896278489 -2078723071595 -755555592471 -203184788193 -31549978434 -1004623091199 -702118496598 -296312511939 -108291721892 -1142875399322 -282096046753 -90972306166 -496615062733 -216561901555 -98804201209 -410575236462 -98809700153 -165714613263 -64841824145 -142537254885 -51002194470\par
\noindent\hangindent=2.4em\hangafter=1 \makebox[2.4em][l]{p9}2840405341192 9341507450442 7790387567377 5275847788499 12643206976100 3550121938730 5888024118780 7087825624067 2398978832046 7721452323497 3881326896150 789238980214 3672729253801 4160419020688 2491722141975 630579578641 4783995834880 1965036477445 698495363726 93497439854 2014011567422 1794391435200 1039375025690 376985591566 49311310194 2526421047422 966451100214 226304318879 58432743867 964592174516 757361118325 327211292160 119088943478 1221880079887 346348381180 79597084064 404040648523 199958575204 81331798679 412448665311 105058170014 127663945194 51556996080 115199412380 32020603305\par
\noindent\hangindent=2.4em\hangafter=1 \makebox[2.4em][l]{q1}240022113886\par
\noindent\hangindent=2.4em\hangafter=1 \makebox[2.4em][l]{q2}85194412889 67607324147 -262302051730\par
\noindent\hangindent=2.4em\hangafter=1 \makebox[2.4em][l]{q3}382876747321 35534598409 8823471463 164165410568 26691369550 143284780682\par
\noindent\hangindent=2.4em\hangafter=1 \makebox[2.4em][l]{q4}-32573557679 211942720001 -359627113468 -49365883408 -13769014452 55846278892 -69279081521 -107866176002 14520627851 -116180282186\par
\noindent\hangindent=2.4em\hangafter=1 \makebox[2.4em][l]{q5}805193832953 -183140311159 369320686625 315085364479 -113469474829 -52093941741 425394328113 106955832677 66317330981 17378819839 -26669472270 132585258636 99621879604 -9929611008 110669984809\par
\noindent\hangindent=2.4em\hangafter=1 \makebox[2.4em][l]{q6}-932745506422 717479653870 -1166926146654 -482611104785 145808749193 197720921117 -671553396382 -419245573198 -80798016330 72155277335 33310113225 36721585044 -523408035134 -162079508146 -69771943506 -11181597279 12690243530 -183545474435 -95660586314 12436905374 -103453392305\par
\noindent\hangindent=2.4em\hangafter=1 \makebox[2.4em][l]{q7}2710599805802 -1082605355762 2064285603275 1168893701202 -462327791528 -389841616246 1797565217017 803592275584 349532832190 37471099168 -42663327783 -32079519370 1039286815375 531827234432 134390558084 19417071611 -17134585497 -16775225405 -31513023419 650919877173 221807776208 82149212966 29820041096 4484647270 229397910120 94361662155 -6207100355 97582741897\par
\noindent\hangindent=2.4em\hangafter=1 \makebox[2.4em][l]{q8}-2965450015222 1666883307884 -3351272368101 -1972414378563 -217935324335 401240991148 -2458748158529 -1646738013678 -261921409853 -307318728382 88651677727 96655215442 -1823698624122 -991377641093 -178145424548 -28888665924 -260347125835 23223608825 12798864399 7040860124 -1032550072169 -636287690794 -86047396480 -34344187799 -139551361889 -5138725927 7241418691 -564552919536 -237925035110 -40256897572 -62942852528 -2205611217 -193499911658 -95302312357 -14708507462 -68809537446\par
\noindent\hangindent=2.4em\hangafter=1 \makebox[2.4em][l]{q9}7171441212299 -3438309323875 7151213356447 5148833767492 -344360095724 -1910741813604 5910557644843 3798942518627 1419822107793 273367807502 -1018859262806 -678624752925 3895498014281 2285343912860 561331181252 219926825222 260093510286 -600721262054 -428790407982 -122264761992 2518795813650 1205982123748 256416421507 43682513096 36365025600 299673379211 -216195199555 -143698377227 -35847317259 1332318674618 634013709308 84899875657 12807794205 219026137401 -47405106259 -39183988481 660241692858 239011274428 42188301521 98212022406 -1448533364 219001777344 77931818643 27180357440 67213596681\par
\endgroup

Check both signs of the absolute value for $a>0$ by clearing $(ab)^4$ and, on opposite signs, $(a-b)^2$. For opposite signs symmetrize the metric before setting $|a-b|=a-b$. Use the Bernstein test below at degrees 40 and 42 respectively, alternating bisections starting with $a$. With $+(uv-p)$ and then $-(uv-p)$ in place of the absolute value we obtain $36,44$ final rectangles for like signs and $36,31$ for opposite signs.

 For the terms of degree 17 the eight pairings are separated, leaving one adjacent pair among nine kinetic factors. In each of the 17 cyclic placements combine the other seven kinetic factors with neighboring pairings into anticommutators. The unwanted order in each anticommutator makes two pairings adjacent and cancels by the lower-degree trace rule. The anticommutator is the particle--hole odd part of $\mathcal J$ up to sign. Bound a run of length $l>0$ by $2(.721/2)^l$ using monic Chebyshev polynomials. At a tangent one may instead split off one factor and use its site mean square $j_s$. For the adjacent kinetic pair use $1/2$ after centering, one if interrupted only by $J$, or $1/4$ if interrupted by a tangent since both ends are then right kinetic factors. Collect equal words before taking norms. There are 494 masked words. Including the unmasked terms adds at most $10^{-15}(29042776567+205579303665j_s/.15262^2)$ per normalized site in the half trace.

For the inverse moments compress $\mathcal A^{-2}$ to $\mathrm R'$ as in Eq.~\eqref{eq:mat-site-inv}, writing the result as $1+C$. Let $G$ be the analogous compression of $\mathcal A^2-1.861$. For $D_c$ bound the mixed trace by the squared column norm of $C+cG$. Combine indices $1,11,\ldots,18$ before estimating $C$. With the normalized site column norm and real inner product, their weighted sum before division by $10^{12}$ is at most
\[
 z_1+2z_{11}+z_{12}+c\|C\|^2+d\operatorname{tr} C+2l\langle C,G\rangle+r\|G\|^2,
\]
using the fourth inverse moment bound in Sec.~\ref{sec:matter-d}. Here $c=29780830308$, $d=-7819453006$, $l=188635023183/20$, $r=4072105577619/400$. Write $j,q$ for the site traces of $\mathcal J^2,\mathcal J^4$ and $e$ for the even particle--hole contribution to $j$. Put $A=1.277$, $R=.901$, $W=c+lR$, $\eta=l(1+RA)/W$, $\zeta=-d/(2W)$. Apply Young's inequality with $R$ to $2\langle C+A\mathcal J,G-\mathcal J\rangle$. The nonconstant part is bounded by
\[
 \begin{aligned}
 &W[\|C+\eta\mathcal J-\zeta I\|^2-\zeta^2+(\eta A-\eta^2)j]\\
 &\quad +(r-lA)\|G\|^2+l(A+1/R)\|G-\mathcal J\|^2 .
 \end{aligned}
\]
Use $\|G\|^2\ge .770602+.861^2-2(.861)(.861362)-2(.0000652)+j-e$ and $\|G-\mathcal J\|\le\sqrt{.770607+.861^2-2(.861)(.861357)}+.077(.010996)$ by the momentum means above.

For the remaining square write $F=I+C=(I+\mathcal J+P-V)^{-1}$ by Sec.~\ref{sec:matter-c}. The positive corrections $P,V$ have norms at most $p=.093872,v=.010996$ and site traces $\le p(.08)^2,v(.077)^2$ by the same shells. At each input $f$ put $u=PFf$, $w=VFf$, $B=(1+\mathcal J)^{-1}$, $Z=B-I+\eta\mathcal J-\zeta I$. Add $2t(\langle u,Ff\rangle-\|\sqrt P Ff\|^2)$ and its analogue for $s,w,V$ to $\|Zf-B(u-w)\|^2$, with $(t,s)=(2.621,2.17)$. Split $(t+\zeta)I,(s-\zeta)I$ off $B(tI-Z),B(sI+Z)$, calling the remainders $R_1,R_2$. Young's inequality on these identity terms costs $(t+\zeta)^2(.08)^2/h+(s-\zeta)^2(.077)^2/k$ after tracing, using $hp,kv$ of the two penalties with $h=24.609,k=40.691$. Bound the rest of the penalties using $\|u\|^2\le p\|\sqrt P Ff\|^2$ and likewise for $w$. The negative quadratic form has matrix
\[
 \begin{aligned}
 D_{11}&=2t/p+2tB-B^2-h,\\
 D_{22}&=2s/v-2sB-B^2-k,\qquad D_{12}=B^2+(s-t)B .
 \end{aligned}
\]
On replacing $\mathcal J$ by $x\in[-.721,.721]$, Bernstein coefficients after clearing denominators give $D>0$ and even part of $\sum R_i(D^{-1})_{ij}R_j$ at most $.162x^2+.85x^4$ (divide by $x^2$ and test in $x^2$). This bounds the maximum over $u,w$. Odd powers vanish and in $Z^2$ the coefficients at $x^{2n}$ for $n\ge2$ are $2n-1-2(\eta+\zeta)$, so sum after replacing $x^{2n}$ by $.721^{2n-4}x^4$. The resulting bound is
$z_1+2z_{11}+z_{12}+696425277+20131354341j+343547145187q+1864082287e$.
For index 2 we need the squared site column norm of the right block of $\mathcal A^{-1}$. In the conventions of Sec.~\ref{sec:matter-c} take $A=s_{\rm w}/p$, $C_0=p-T A$, $\Delta=(1-z^2)p^3$, $L=C_0-\Delta$. Eliminating the left field gives $(L^\dagger)^{-1}A$ up to unitary changes of basis. Write
\[
 L^\dagger L=I-F+O,\qquad F=2p\Delta-\Delta^2 ,
\]
where $O$ changes particle--hole grade. Throughout $|l|\le.9$, $\|\Delta\|\le.031598$ by the radial estimate in Sec.~\ref{sec:matter-c} with $10^4$ intervals, and $0\le F\le 2V<.0305$. Thus $\|Lv\|\ge.94\|C_0v\|$ and $\|Lv\|\ge.4966\|v\|$ since $\sqrt{1-.721}-.031598>.4966$.
Expand $(L^\dagger L)^{-1}$ through $F-O$ with remainder $(F-O)(L^\dagger L)^{-1}(F-O)$ and take the site trace between two factors of $A$. The odd linear term drops out. For $O$ in the remainder use the relative bound and the even part of $(C_0^\dagger C_0)^{-1}$, at most $1/(1-.721^2)$. The site column norm of $(C_0^\dagger C_0-I)A=-p[T,A^2]+A[T,pA]$ is at most $\sqrt j$ by the contraction $(p,-A)$ and the two grades in $\mathcal J$. The correction $\Delta TA-AT\Delta$ costs at most $.031598(.112+\sqrt{.139})$ on these columns by the switch volume and the mean of $A^2$. Use the absolute bound for $F$. The mixed inverse moment is at most
\[
 \begin{aligned}
 &.139+.0305(.112)^2\\[-1pt]
 &+\left[
 \frac{\sqrt j+.031598(.112+\sqrt{.139})}{.94\sqrt{1-.721^2}}
 +\frac{.0305(.112)}{.4966}\right]^2.\end{aligned}
\]
For indices $4,7,9$ combine the mean $t$ terms first, using its lower bound $.861357-.0000652$ since $z_4\ge2(z_7+z_9)$. For $j_s$ use the spin part of $j$, bounded by $j-e+2.352\cdot10^{-8}$ with the Fourier tail. Take half the weighted bound for the half trace and add the degree-17 costs. Apply this joint estimate to a single-site insertion to see it is nonnegative before enlarging the tangent weights. For all 220 offsets and four ranks use the weights of Sec.~\ref{sec:matter-c}. For nonzero nearest points of nested affine hulls the cosine is the smaller distance from zero divided by the larger. Bound reciprocal squared norms by chords and maximize over the distances in 2048 equal subintervals. The cumulative dimensionless bounds through the four ranks are $1.347526,2.462784,3.430099,4.207973$.

\emph{The two commutators with the packet.}
We give the frequency bounds in some detail since the mask $B$ interrupts one of the two resolvent products. Integrating one frequency by residues in the alternating trace leaves, up to sign, $[f,R]$ and $[f,R(B+SBS)R]/2$ at the same frequency. Indeed the integral of two resolvents of energies $a,b$ is their sign difference divided by $2(b-a)$, with value zero at equality. In the product both sign changes must occur, so the two energies adjacent to $B$ have like signs. Partial fractions then give the single integral.

In the following calculation let $x_0=.5176$, $t=\omega^2$, $d=x_0^2+t$, $s=t/d$. Use the projected lower bound $\Gamma=d+g(t)$ in place of $b^{-2}$ above, where
\[
 g(t)=
 \begin{cases}
 t(.721-t)/(1+t),&t\le.208,\\
 kt/(k+t),&t>.208 .
 \end{cases}
\]
Here $k=13338/86875$. In the maximization defining $b^{-2}$ use $h=t$, $\lambda=t/(1+t)$ on the first branch. On the second use $p=(1-\sqrt{1-.721^2})/2$, $h=.721/2-p$, $\lambda=t^2(p+h)^2/[h(1+h)(p+t)^2]$. The maximum over momenta then occurs at $p>k$.

At the exposed $\mathrm R'$ ends of the trace keep the spatial weights. Let $A_y^2$ be the sum of the two participating $w_j^2/\sum_i w_i^2$ for distinct ranks and the largest single fraction for equal ranks. Use
\[
 \begin{gathered}
 D=\Gamma/d,\qquad D_e=D+\epsilon z_0/d,
 \\
 z_0=\begin{cases}
 (1+t)^{-1},& t\le.208,\\
 .47,& t>.208
 \end{cases}
 \end{gathered}
\]
with $\epsilon=.070$ for distinct ranks and $.105$ for equal ranks. The right Schur complement is at least $dD_e A_y^2$ as a form. Here is a finite way to check this extra weight. Write $G=|D_w|$, $Y=[iT,U_w]$, $C=[iT,D_w]$ as in Sec.~\ref{sec:matter-c}. In $GY+YG=C+U_w C^\dagger U_w$ use Eq.~\eqref{eq:mat-polar}'s edge estimate with $1.442G$ on the second term. On the first use
\[
 \mu=1.342,\quad B'=.292-(.267+\epsilon) A_y^2,
 \quad J=I+2B'/\mu .
\]
For each of the seven choices of weights check
$H_\pm+20(B')^2/\mu\le\mu JGJ$ with the edge forms of Sec.~\ref{sec:matter-c}. This is a convex feasibility test. In the finite matrix test there replace $\lambda$ by $\mu$, $H_\pm$ by $J^{-1}(H_\pm+20(B')^2/\mu)J^{-1}$ and use the periodic cell with cosine multiplier $1.014$ ($1.014\cos(\pi/19)>1$). Allow two positive weights per folded edge with product at least one and set both to one on ties. Impose the inverse inequality by a block Schur complement. Reducing one weight of each pair to the reciprocal of the other preserves feasibility.

To find weights directly, initialize the logarithms of the 495 independent weights to zero and use reciprocal weights on reverse edges. Maximize the least eigenvalue of $\mu Q_r-H'_+$ by limited-memory BFGS using the Rayleigh quotient of the matrix derivative on a minimizing unit eigenvector. Spin reversal covers the other sign. Once the trial eigenvalue exceeds $.0041$, round the forward weights to multiples of $10^{-10}$ and take exact reciprocals. Check positivity of the on-site matrices before inversion and of $\mu Q_r-H'_+-.004I$ by interval elimination. Only these inequalities are needed from the search.

Since $G\le5$, the two bounds together give $2\{G,.988-(.267+\epsilon)A_y^2\}$ on each vector in the bilinear estimate for $2|\langle u,GYv+YGv\rangle|$. Integrating between $e^{-rG}$ on both sides gives the corresponding bound on $Y$. Taking opposite $T$ eigenspaces gives $1+\mathcal J\ge .012+(.267+\epsilon)A_y^2$. Use this on the retained fraction $1-\lambda\ge z_0$ of the Schur estimate. The unweighted bound still applies everywhere.

Normalize Hilbert--Schmidt squares by $3.003\,e_f\,128K^3$, where here $e_f=\sum_j(f_{j+1}-f_j)^2/19$ for one axial factor. For the product rule we need the one-ended commutator with one $\mathrm R'$ projection and the two-ended one with both projections. Write $U/d$ and $Q/d$ for their norm bounds, retaining the tangent weights at exposed ends. The following scalar formulas specify the quadrature. Put
\[
\begin{aligned}
 A&=.026386126,\quad B_0=.031929762,\\
 a&=1.094+2t,\quad w=1+t,\quad c=a/(a+w-\Gamma),\\
 c_2&=c-\Gamma(1-c)/(a+w-\Gamma),\\
 A'&=A-.00325(t/w)^2,\quad
 z_*=t+t(.145)^2/[t+(.145)^2].
\end{aligned}
\]
With the saving $p_0$ specified below, use
\[
\begin{aligned}
 D^2 U^2&=A+B_0[c\Gamma-z_*]_+,\\
 Q^2&=\min\left\{\frac{A'c_2}{D^2},
 \frac{Ac-p_0}{DD_e},\frac{A'c}{DD_e}\right\}.
\end{aligned}
\]
When $p_0>0$ also minimize $D^2U^2$ against
\[
\begin{aligned}
 &\ell(Ac-p_0)-A\nu\Gamma(.997/w+.003/a)\\
 &\qquad+B_0\{c[\Gamma-\ell z_*]_++\nu z_*\Gamma/w\},
\end{aligned}
\]
with $\nu=1/(2h)$, $\ell=1+h/2+\nu$ for $h=.58,.64,.70,.76$.

To see the origin of these bounds, complete the decoupled low $\mathrm L'$ modes with spin kinetic term and either sign of an anticommuting mass $.24(1-|l|^2/.34^2)_+$, averaging the two estimates. The sign leaves every right-to-right resolvent unchanged. Put $y=p_w^2$, $b=zy$ with $z$ here the fine switch, $r=|s_{\rm w}|^2+b^2$, $P=\sqrt{r+t}$, $\tau_3$ the particle--hole sign and $T$ the skew pairing matrix. The row
$W=(b/P,(s_{\rm w}-i\tau_3\omega)/P)$
eliminates the left column after multiplying the output by $\tau_3$. The right inverse row is $G_1^{-1}W\tau_3$ with
$G_1=P+(s_{\rm w}-i\tau_3\omega)T/P$.
Write $G_1G_1^\dagger=L+O$ in even and odd parts under $\tau_3$, $L=1+r+t-b^2/(r+t)\in[w,a]$. For $M=\Gamma(L+O)^{-1}$,
\[
 M_{\rm even}=\Gamma(L-OL^{-1}O)^{-1}\le cI,
 \qquad (M^2)_{\rm even}\le c_2 I .
\]
Indeed $O=(L-\Gamma)^{1/2}V(L-\Gamma)^{1/2}$ for a contraction $V$. In either parity block the diagonal $E$ of $M$ therefore obeys $E\le cI$. The corresponding block of the square satisfies $(M^2)_{\rm diag}\le E-(\Gamma/a)E(1-E)$. This follows by writing $M^{-1}-1$ with diagonal blocks $S,H$ and off-diagonal $\sqrt S V_{12}\sqrt H$. For $Y=\sqrt S V_{12}H(1+H)^{-1}V_{12}^\dagger\sqrt S$, the off-diagonal square is bounded by $E(Y-YS^{-1}Y)E$, with $E=(1+S-Y)^{-1}$.

Let $K_f=[\mathcal A,f]$ on this completion and split $W\tau_3 K_f$ into columns $B_l,B_r$. Their total square is $\le A$ and $\|B_l(r+t)^{-1/2}\|_2^2\le B_0$ with the spectator mass square included in $r$ for this last norm. After left elimination the second column becomes $B_r-B_l[b/(r+t)]T$. The cross term drops under parity and mass-sign averaging. Since $(r+t)[1-b^2/(r+t)^2]\ge z_*$ with $z_*$ the scalar in the quadrature, this saves at least $z_*$ times the weighted left square. For the alternative use $M\le\ell M_{\rm even}-\nu\Gamma L^{-1}$ by Young's inequality and $M_{\rm odd}M_{\rm even}^{-1}M_{\rm odd}=M_{\rm even}-\Gamma L^{-1}$. Here $p_0$ bounds the saving in the trace with $M_{\rm even}$ on the kinetic columns and the spectator mass costs $<.003A$. With both ends projected, Cauchy--Schwarz puts $M^2$ at either end, or one may use $M_{\rm even}$ at one end and the weighted bound $D_e$ at the other. The second row projection alone reduces $A$ to $A'$ because outside the switch it removes $t^2(y-y')^2/[(y+t)(y'+t)]$ from the symbol difference square between two momenta. These alternatives give the three bounds on $Q^2$.

\emph{Numerical details for the commutator bounds.}
The kinetic and weighted left squares can be checked by Parseval. Use half the mean squared axial derivative of $(b,s_{\rm w})$ and of $(b^2,b s_{\rm w},\omega b)/(r+t)$ respectively. The second identity follows by subtracting the projections onto the two left columns at the two momenta. Include the spectator mass in the first bound with rank fraction $1/2$ and a further $1/2$ since the output projection kills the spectator. The packet difference under a displacement $m$ costs at most $1.001 e_f |m|^2$ in normalized square by axial telescoping, using the periodic chord for each component. For $A'$ the scalar $y$ alone gives $>.01397$ in the full square before the half. Excluding each endpoint inside $.9$ costs at most $.30(1.005)(.900001)^3/(6\cdot3.14^2)$ by $|\nabla y|^2\le.30$ and the second moment of the packet transfer.

The nonzero values of $10^9 p_0$ are given in order of increasing upper endpoint $1000t$ at
$1,\ldots,10$, $12,15$, $20,25,\ldots,100$, $110,120,\ldots,150$. Use zero above these intervals.
\[
\begin{array}{rrrr}
4352079&4336433&4320671&4304838\\
4288960&4273056&4257140&4241223\\
4225311&4209410&4130966&4036857\\
3864544&3784934&3702514&3615918\\
3524519&3428483&3328444&3225138\\
3119212&3011160&2925305&2814254\\
2702236&2589409&2475894&2361809\\
2247267&1813607&1583062&1352993\\
1124388&898294&&
\end{array}
\]
Here is a way to verify the saving. Set $X_0=M_{\rm even}-\Gamma L^{-1}=L^{-1}O M_{\rm even}O L^{-1}$, bounded between zero and $m_0 I$, with $m_0=\max_{w\le l\le a}\{a/(a+l-\Gamma)-\Gamma/l\}$. Let $E_f$ be the sum of the three squared central differences of the packet. With traces normalized as above, a bound on $\operatorname{Tr}X_0 W E_f W^\dagger$ is
\[
 Y_0=\tfrac12\left[
 \frac{a}{\sqrt{2a-\Gamma}}\!
 \left(\frac{\sqrt{.02329\cdot1.086}}{1+2t}+\sqrt{8q}\right)
 +\sqrt{m_0 k}\right]^2\!.
\]
Here $k$ is the momentum mean of $P^2[b/P^2-1/w]^2$. For $q$ take the mean squared norm of the difference of the two matrices
\[
 \begin{gathered}
 \frac{W_+^\dagger W_+}{L},\qquad
 \frac1{1+2t}\begin{pmatrix}
 y+t&s_{\rm w}-i\tau_3\omega\\
 s_{\rm w}+i\tau_3\omega&1-y+t
 \end{pmatrix},
 \\
 W_+=(P,(s_{\rm w}-i\tau_3\omega)/P).
 \end{gathered}
\]
Indeed replace $W$ by $W_+\operatorname{diag}(1/w,1)$, paying $\sqrt{m_0 k}$. In $OL^{-1}W_+$ the row $((s_{\rm w}-i\tau_3\omega)/P,-P)$ multiplies the commutator of $\operatorname{diag}(T,T)$ with the first matrix, reversing $\tau_3$ in the matrix on the left of $T$. The row after $M_{\rm even}^{1/2}$ costs $a/\sqrt{2a-\Gamma}$. Replacing the matrix by the second costs $\sqrt{8q}$ on site columns. The remaining two commutators are with $y,s_{\rm w}$. Their cross terms cancel by adjunction and spin trace. Their summed site square is $j$ above, of mean at most $.02329$, and each axial residue carries at most $1.086 e_f$ in central differences.

For the kinetic commutator use the comparison $K_g=-i\sum_j(\nabla_j f)\partial_j H_0$ with central differences and the unswitched kinetic symbol $H_0$ ($b=y$). Write $P_g=K_g K_g^\dagger$. The scalar checks needed are
\[
\begin{aligned}
 &\|W\tau_3 K_g\|_2^2\ge.02563,\quad
 \|W\tau_3(K_{\rm kin}-K_g)\|_2^2\\
 &\hspace{10mm}\le .0111^2+.000378/2+
 2\sqrt{10^{-6}(.000378/2)},\\
 &.051483\operatorname{Tr}E_f\le\operatorname{Tr}P_g
 \le .051486\operatorname{Tr}E_f,\\
 &\operatorname{Tr}P_g E_f^+ P_g\le.00737 .
\end{aligned}
\]
The superscript $+$ denotes the inverse on nonzero entries only. For the second check sum the squared difference between $f(x+m)-f(x)$ and $m\cdot\nabla f(x)$ against squared Fourier coefficients through $|m|\le9$. Bound the two tails by subtracting the retained axial second moment from $.205937229313/4$ and using the triangle inequality. The skew part alone costs $<10^{-6}$ in square by antisymmetrizing the kernel before summing. Only this part pairs with the switch correction, whose square is at most $.000378/2$ by the axial derivative test on $b-y$. The output row halves these full squares by the Clifford trace.

For the last check form $M_{ij}=\partial_i U_w\cdot\partial_j U_w/4$ in real Wilson coordinates. Replacing both packet gradient directions at a displacement by one gives at most $(.006195+2\cdot.006913)/3$ by the means of $M_{11}^2$ and $M_{11}M_{22}+2M_{12}^2$. Pairing opposite displacements bounds the correction by $.017\cdot.243/6.006$. In detail, for each scalar or bivector coefficient matrix $B$ of $(\partial_i H_0\partial_j H_0)_{ij}$ at displacement $m$, the two errors together are at most $|\nabla f(x+m)-\nabla f(x)|^2\|B\|_2^2$. For unit directions $u,v$, put $\alpha$ equal to the fraction of the two squared lengths at $u$. This is the inequality
\[
 \begin{gathered}
 |u^t Bv|^2-\alpha|u^t Bu|^2-(1-\alpha)|v^t Bv|^2
 \\
 \le(1-2\sqrt{\alpha(1-\alpha)}|u\cdot v|)\|B\|_2^2 .
 \end{gathered}
\]
For skew $B$ restrict to their plane. For symmetric $B$ the form on the right minus the left is a positive matrix minus one square on that plane. Its determinant has nonnegative coefficients after substituting $2\sqrt{\alpha(1-\alpha)}=1/(1+x)$, $|u\cdot v|=1/(1+y)$ and clearing denominators. The squared gradient difference summed over $x$ costs $.017 e_f |m|^2K^3$ by packet autocorrelation, and the squared coefficients weighted by $|m|^2$ sum to at most $.243$ by Parseval applied to the momentum derivatives of the products.

For these smooth Wilson means use $208^3$ midpoints with error at most $6\cdot10^{13}/(e^{52}-1)$ by continuation in one coordinate at a time to a strip of half-width $1/4$. For the axial second moment the tail subtraction requires a sharper bound. By Parseval this moment is the mean of $M_{11}$. With $b_i=1-\cos l_i$, the squared Wilson norm $|D_w|^2$ continues to $G_2=1+2\sum_{i<j} b_i b_j$. Then
\[
 M_{11}=\frac{1}{4G_2}
 -\frac{\sin^2 l_1(b_2+b_3)^2}{4G_2^2}.
\]
In each such strip $\operatorname{Re}G_2>.74$, $|\sin l_1|<1.032$ and $|b_2+b_3|<4.032$, hence $|M_{11}|<9$. Telescoping the three midpoint rules bounds the error by $54/(e^{52}-1)<1.5\times10^{-21}$. The grid mean is below $.05148430730256$, giving the ceiling $.205937229313/4$ used above.

For the switch use radial intervals of width $1/400$ in $(|l|^2-.1156)/.6944$, including the inner ball. At radii $l_-,l_+$ enclose $y$ between $l_-^2/4-l_-^4/48$ and $l_+^2/4+l_+^4/24$. Pad radii by $10^{-6}$ in shell volumes and use the spherical mean of the squared axial coordinate. On the exterior use $y\ge.18$, $\overline{1-y}<.139$, $\overline{(1-y)^2}<.049$ for $q,k$, or subdivide directly. Bounds can be refined by interval subdivision throughout.

Now let $p=.051486$ and take
\[
\begin{aligned}
 V_0&=pY_0+\sqrt{(.00737-.102966p+p^2)Y_0(m_0-2Y_0)/2},\\
 i_0&=V_0/(.02563m_0),\\
 e_0&=\|W\tau_3(K_{\rm kin}-K_g)\|_2^2/.02563 .
\end{aligned}
\]
Indeed $V_0$ bounds $\operatorname{Tr}X_0 W\tau_3 P_g\tau_3 W^\dagger$ by centering $X_0$ at $2Y_0$ and $P_g$ at $p E_f$ before Cauchy--Schwarz, using $4Y_0\le m_0$ and the half trace. The angle between the normalized kinetic column and its comparison has sine at most $\sqrt{e_0}$. Applying the isometry with components $\sqrt{X_0/m_0},\sqrt{1-X_0/m_0}$ to both columns therefore bounds the fraction charged to $X_0$ by
$m_0(\sqrt{i_0(1-e_0)}+\sqrt{e_0(1-i_0)})^2$ for $i_0+e_0<1$. Subtract this and $\Gamma/w$ from $c$, take the positive part and multiply by $A-.000132423/2$ to check the table. In these checks use upper bounds for $m_0,Y_0,i_0,e_0$ in sequence, testing the two stated conditions with those same bounds.

\emph{Integrating the bounds.}
Write $B=(1+J)/2$ with $J$ a reflection. For $RJR$ we can shift both uncommuted resolvents by the same imaginary scalar. The added anticommutator with $J$ cancels against the alternating trace since $J$ commutes with both onsite tangents. For $R S J S R$ Plancherel gives $\int\|[f,SR]\|_2^2d\omega=\int\|[f,R]\|_2^2d\omega$ by disjoint half-line supports, also with one right end projected. Thus the identity part and half of the reflection part admit the shift. Cauchy--Schwarz in frequency handles the other half. In units of $e_f$ the bound for each rank class is
\[
\begin{aligned}
 &\frac{3.003}{8 x_0^4}(3T+\sqrt{I J_0}),\\
 I&=\langle (1-s) U^2\rangle,\qquad
 J_0=\langle (1-s)^2 Q^2/D_e\rangle,\\
 T&=\langle(1-s)^{3/2}QU\sqrt{g_e}\rangle,\\
 g_e&=\begin{cases}(1-s/D_e)/D_e,&2s\le D_e,\\
 1/(4s),&2s>D_e .
 \end{cases}
\end{aligned}
\]
The shift minimizing the projected square uses $i\omega/(dD_e)$ on the first branch and $i/(2\omega)$ on the second. Brackets denote uniform means in $\alpha=\arctan(|\omega|/x_0)$. On each of $N=4096$ equal intervals in $\tan(\alpha/2)$, numbered $i=0,\ldots,N-1$, use mass $4N/[\pi(N^2+i(i+1))]$ as an upper bound. Write $s_-,s_+$ for endpoint values of $s=\sin^2\alpha$. Evaluate $D,D_e$ from below using $g(t_-)$ and $z_0(t_+)$ with $(1-s_+)/x_0^2$ for $1/d$. Use $c_+$ for $c$, the lower endpoint of $D$ times $x_0^2/[(1-s_-)(a_-+w_--\Gamma_-)]$ as a lower bound on $\Gamma/(a+w-\Gamma)$, and $c\Gamma-t=x_0^2+g-\Gamma(w-\Gamma)/(a+w-\Gamma)$. Use $t_-$ for the subtraction in $A'$, $t_+$ for the saving table, and $s_-,D_{e,\min}$ for $g_e$. In the alternative for $U^2$ fix $z_*$ at $t_-$, then take upper endpoints in positive terms and lower endpoints in subtractions. Use limits on the last panel. With upward rounding at $10^{-11}$ in the weighted sums for $I,J_0$, the respective ceilings for $(I,J_0,T)$ in units $10^{-11}$ are
\[
 \begin{array}{c|rrr}
 &I&J_0&T\\ \hline
 \text{distinct}&1143220172&288165590&511881278\\
 \text{equal}&1143220172&250445802&478750956
 \end{array}
\]
giving $.110329175,.103097725$.

For clarity, the three corners of the parameter triangle contribute $3\cdot128K^3/2$ after the half trace. Each rank square has side at most $.062502$ including endpoint padding. For distinct ranks the fractional speed integrates to $\int_0^1 16\,du/[u^2+(1-u)^2]=8\pi<25.2$. The two normalized spatial weights have squared sum at most one, so the twelve ordered pairs cost six by Cauchy--Schwarz. For equal ranks use the three spacings between the two ordered parameters and the endpoints. Normalizing their vector maps each half square to a spherical octant. For the matrix $Y$ of the three poles and unit spacing vector $v$, the squared differential summed on two orthogonal tangents is
$[3-|Y^tYv|^2/|Yv|^2]/|Yv|^2\le2$
by nonnegative pole cosines. The common tangent change is allowed by antisymmetry. The two octants give $16^2\pi<805$ for each of four equal ranks. In two of six orders the constant references come first. Their successive poles enclose an angle $\theta$ in place of $\pi/2$, both in the first speed integral and in the octant area. For the area use reference columns $(\cos\theta,\sin\theta,0),(1,0,0),(0,0,1)$ first, then the same differential bound by multiplication of nested cosines. Reversing one reference pairs $\theta$ with $\pi/2-\theta$. The mean factor is therefore $5/6<.834$. Thus the phase per center is bounded by
\[
 \begin{aligned}
 &192K^3(.062502)^2\big[4.208+.003478718750\\
 &\quad{}\times(.1104\cdot5\cdot25.2^2+.1031\cdot4\cdot805\cdot.834)\big].
 \end{aligned}
\]
Here $K=19$, and $.003478718750$ bounds $e_f$.
 Before residue normalization the amplitudes from the center out are {\scriptsize 921823647013, 919389089643, 911940470448, 899445084058, 881991100787, 859745254144, 832885283498, 801561733291, 766112097295, 727018481842, 684842608923, 640170026469, 593683353385, 546133389450, 498231857182, 450540949235, 403694729416, 358346599704, 315038245819, 274081341764, 235529791186, 199876430031, 167401995558, 138161949947, 112087326801, 89157044587, 69552367998, 53209205757, 39866288827, 29075884824, 20576005708, 14189141745, 9562785187, 6288532139, 3978288722, 2382874092, 1305969655, 568314577}.
\emph{Varying the frozen exterior.}
For two completions agreeing through radius $r\ge3$, the tangent $E$ at the site carrying $f^2$ is unchanged. Write the other tangent as $F$. At either anchor, after adjunction if necessary, the word and its alternating partner use
\[
 \operatorname{Tr}E R_u(S/2)R_v F R_v B R_u .
\]
First change $F$, then the two resolvents to its left together with the sign, then the two to its right. For the middle change, under the $v$ integral move the sign with a minus sign onto the unchanged $R_v$. This holds even for different assignments on the two sides of $F$ by the mixed spectral identity proved below for the longer steps. Thus $B$ stays fixed and each difference has one signed arrival at $F$. A change of Hamiltonian costs $2c_d$, split equally between the two chains from $E$ in the sense of taking a square root on each.

Here is the resulting quadrature for the variation. For a witnessing axis at absolute anchor offset $h\le37$ write
\[
 p_n=\max_{1\le d\le5}\sqrt{c_d}L_n(19r-h+d),\qquad
 \mathcal D(A)=\min_{0\le n\le45}p_n A_n .
\]
Write $\mathcal D_0$ for $c_d$ set to one. Use the incident series above, denoted by $V^a_u,J^a_u$, and their operator versions $V_u,J_u$ with the direct term included in the joint derivative bound, omitting the incident gains. Normalize the frequency measures as above by $2x_0/(x_0^2+u^2)$ relative to $du/(2\pi)$ and similarly for $v$. Set
\[
\begin{aligned}
 b_v&=\Gamma(v^2)^{-1/2},\qquad
 T_j^2=\langle (V_v)_j^2\rangle_v,\quad L=V^a_u T,\\
 H(l,k)^2&=\langle [b_v(J_v)_l(V_v)_k]^2\rangle_v,\qquad
 a_u=(x_0^2+u^2)p_y(u).
\end{aligned}
\]
Here products of series mean convolution. The three contributions, from $F$ and the two pairs at frequencies $u,v$, sum to at most
\[
\begin{aligned}
 \Big\langle a_u\Big[
 &\mathcal D_0(L)^2/2+
 b_u\mathcal D(J^a_u)\mathcal D(LV_uT)\\
 &+\min_j p_j\sum_{l=0}^j L_{j-l}\mathcal D(V^a_u H(l,\cdot))
 \Big]\Big\rangle_u .
\end{aligned}
\]
Indeed Plancherel removes $S$ in the squared norm of the arrival with one $v$ resolvent, even after twist differentiation. For a change at $u$ pair this arrival with the continuation through $v$ by Cauchy--Schwarz. For a change at $v$ put the scalar norm of the final order-$l$ factor on the unsigned chain before Cauchy--Schwarz. This explains the weight inside $H$ and permits an independent twist order in each summand. The two positions cancel the sign's factor $1/2$ in either resolvent change.

Use the 128 panels above, bounding the derivative series at the lower frequency with incident factors bounded over the panel. Multiply by $128K^3\cdot3(.062502)^2/(4x_0^2)$, sum the three axes and average the angular costs with axial packet weights $f_h^2/19$ including both signs of nonzero offsets. The anchor uses the normalized spatial fractions $w_j/(\sum w_i^2)^{1/2}$ and the remote tangent uses the bound one. In the alternating trace stack both tangents at the anchor and use the corresponding row at the remote end. Thus each angular cost uses the square root of the sum of the two squared tangent bounds at the anchor. Average over the six orders before summing ranks. For transverse averages at fixed signed axial offset, use the same angular weights on both incident columns before Cauchy--Schwarz, with the transverse mean of $B_y$ in $p_y$ by concavity. For the short variations the following numerical inputs specify these transverse means. Write $k=\min(h\bmod19,(-h)\bmod19)$. Upper angular factors, read across rows for $k=0,\ldots,9$, are
\[
 \begin{array}{rr}
 2195.710662568&2362.165403168\\
 2440.787806389&2418.550292628\\
 2354.108237950&2359.426822670\\
 2494.812106586&2560.449694245\\
 2514.967155657&2361.813937059
 \end{array}
\]
Use $\sigma=(1+\overline{B_y})^{-1}\ge.97582^2$ for $k\ge6$ and $\ge.97779^2$ otherwise with these angular weights. The angular factors include the rank sums and exclude the packet weights and the common prefactor displayed above. For $r\ge13$ one can use $h=37$, $B_y\le.069621$ and angular factor $3.215\cdot25.2^2+4\cdot805\cdot.387$.

For use as numerical inputs, the next table gives upper bounds $h_r$ on half the variation over completions through $r$. It also gives the stationary strengths $f_r^{\rm ph}$ including rounding allowances. For the real phase frozen at radius 13 start from zero at radius two, with
$h_2=32876.950960225$ by the initial estimate. At each extension through 13 project the preceding value onto $[\sup\phi-h_r,\inf\phi+h_r]$, with $\phi$ ranging over the compatible radius-13 values. This interval is nonempty and the displacement is at most $h_{r-1}-h_r$. The first subtraction gives $29408.522901955$. Beyond 13 use the whole variation at the preceding phase cut for each difference. The last entry at 44 is padding. Unlisted phase strengths vanish.
\[
\begin{array}{r|r|r}
 r&h_r&f_r^{\rm ph}\\\hline
 3&3468.428058271&29408.52291\\
 4&291.334700892&3177.09335922\\
 5&38.212339851&253.122366664\\
 6&5.673876897&32.538463814\\
 7&1.104456244&4.569422026\\
 8&.272110247&.832346069\\
 9&.079875067&.192235338\\
 10&.026528494&.053346749\\
 11&.009227477&.017301113\\
 12&.003301961&.005925562\\
 13&0&.003302008
\end{array}
\]
\[
\begin{array}{r|r@{\qquad}r|r}
 r&f_r^{\rm ph}&r&f_r^{\rm ph}\\\hline
 14&.017010456749&30&2.0793034431\,10^{-8}\\
 16&.006136011766&32&4.785289490\,10^{-9}\\
 18&.000754355773&34&1.116099741\,10^{-9}\\
 20&.000108695981&36&2.727826166\,10^{-10}\\
 22&1.689379109\,10^{-5}&38&7.257243141\,10^{-11}\\
 24&2.853651915\,10^{-6}&40&2.081527440\,10^{-11}\\
 26&5.233195238\,10^{-7}&42&6.100219089\,10^{-12}\\
 28&1.015169494\,10^{-7}&44&1.794686152\,10^{-12}
\end{array}
\]

\emph{Strengths in the moving intervals.}
Label the bins $256(4q+j)+l$ with $q=0,1$ for the two outer quarters, $j=0,\ldots,3$ the moving rank, $l=0,\ldots,255$ in order of fractional progress. Each has duration $1/4096$. Start with the stationary list in every bin. Add $8\sum_y R_y d_y$ at radius one. The 24 further column steps are the eight and twelve in the two groups specified above and the four ending at $48,52,56,110$. Only the first twenty enter the short propagation bound. Radii outside this column list and radius one carry only their phase entries.

In each group use $P=T_4$ or $T_{22}$ respectively. At step $j$ let $k$ be the next step of that group, $T_k=0$ at the end. Put $Q_j=(T_j^2-T_k^2)/P$. With $\mathcal I(g)=\int\sum_y R_y p_y g\,d\omega/(2\pi)$, add
\[
 32\mathcal I\left(\frac{Q_j+\lambda_j^2 P}{2\lambda_j}\right).
\]
Indeed the two column changes and the lift give $2\cdot64/4$ times $\sqrt{\mathcal I(Q_j)\mathcal I(P)}$. Fix the panel bounds on $T$ before differencing. For the four longer steps use $32\mathcal I(T_j)$. Values of $10^{10}\lambda_j$ in the two groups, in order, are
\[
\begin{array}{@{}rrrr@{}}
364951025113&48579922268&9618812912&2584093152\\
818713526&320437890&162411895&39381047\\\hline
676702787259&210336152734&67454893225&24866407043\\
9651826007&2510924553&698234902&211767210\\
67424888&22623200&8136350&3344840
\end{array}
\]
To evaluate $\mathcal I$, sum over $19^3$ offsets, taking $R_y$ from the bin endpoints and the minimum of $k=t^2+(1-t)^2$ on the bin. For $\tau_\pm$ the endpoints of a frequency panel in $\omega^2$, put $g(t)=t+.816t/(.90+t)$. Replace $p_y\,d\omega/(2\pi)$ for both signs together by the panel mass upper
\[
 \frac{x_0^2+\tau_+}{1+g(\tau_+)}
 \frac{1+B_y/[1+g(\tau_-)]}{256x_0}
\]
using the limit at infinity. Both factors use monotonicity. This gives all 35 strengths per bin. As a check the first four in bin zero are approximately $436945,19003,31997,3697$.

\paragraph{Successive commutators.}
The radii and strengths of the short steps now determine how far the preparation can carry a perturbation. We expand in chains of overlapping cubes. A chain that doubles back to the preceding cube would overcount terms already included in the evolution. Take Hermitian generators (multiply skew generators by $i$) and a Hermitian test, using an off-diagonal spectator block if needed. Starting at the test, evolve the omitted sum backwards. At each step stop on the omitted terms meeting the test. For the remaining sum delete all retained generators meeting the current test support. The reduced evolution misses the test, leaving by Duhamel a commutator with a deleted generator. Repeat on the reduced list, extracting $2f_i\,ds$ per step of radius $i$. For successive radii $a,i,b$ and displacements $u,v$, deletion enforces
\[
 |u|_\infty\le a+i,\quad |v|_\infty\le i+b,\quad |u+v|_\infty>a+b .
\]
The generators nearly commute, allowing a smaller bound than the product of norms. Call a generator divided by its strength a regular test. Before register projection, two regular tests have commutator norm $\le\eta=.0008$ on moving intervals and zero on stationary ones. Use Schatten bounds $\|A\|_1/4$ and $\|A\|_2\|B\|_2/2$ for quadratic lifts and their commutator. Scalars commute. Sum over $19^3$ offsets on each of 2048 moving intervals. At the first cut $\sum R_y^2/(\sum R_y)^2\le.0006310600$. For the other cuts the largest $\max_y(R_y T)/\sum_y R_y T$ over 128 frequency panels at each of the 24 noninitial column steps listed above is at most $.001542824404$. Indeed for a squared displacement bound $A$ the trace norm of each integrated difference term costs
$64\sqrt{A\int\sum_y R_y p_y T\,d\omega/(2\pi)}$. By orthogonality of the incident columns the squared Hilbert--Schmidt norm costs $64A\int\max_y(R_y T)\,d\omega/[2\pi(.5176^2+\omega^2)]$. Taking $p_y\ge.5176^2/(.5176^2+\omega^2)$ the squared ratio is at most $.001542824404/(64\cdot.5176^2)$, or $.0006310600/(64\cdot.5176^2\cdot.75^2)$ at the first cut, both below $.0001$. The lift factors give $8(.0001)=\eta$.

Projection onto the register space can spoil this near commutativity. We can still improve on the product of norms because the next cube can restore only those components lost at sites it covers. Delay register projection $\Pi$ on the new sites of the current cube missed by later steps. For each outgoing radius take a diagonal element of the whole Hermitian sum on one unit $\psi\in\operatorname{ran}\Pi$, before bounding individual displacements $v$. For regular $X_0$ decompose $(1-\Pi)X_0\psi$ by sets of failed sites. Assign each set's weight to one site before summing over $v$. The mass in the next cube then bounds the fraction $\sigma_v$ of squared norm it can restore. Write $M=i[Y_0,A]/2$ for the next normalized generator $Y_0$ and observable $A$ evolved with the current cube deleted. Let $F$ bound $M$ and $G$ its analogue for an arbitrary test on both cubes (the preceding cube stays inert). Set
$m=\|\Pi M\psi\|/F$, $\omega=\Pi M\psi/(Fm)$, $z=|\operatorname{Im}\langle X_0\psi,\omega\rangle|$, $q=\|(1-\Pi)X_0\psi\|$. Then
\[
 z\le\sqrt{1-q^2},\qquad
 mz\le q\sqrt{\sigma_v(1-m^2)}+\eta G/(2F)
\]
by restoring the full inner product and applying Jacobi with $[X_0,A]=0$.

During a gap $s$ both vectors evolve. Put $S_0^2=1-z^2$ and $r^2=(\|(1-\Pi)X_0\psi\|^2+\|(1-\Pi)X_0\omega\|^2)/2$. Assign this mean leakage to sites at each instant with one distribution for all incident terms. For a unit strength term let $h_0^2$ be its mean squared leakage and $\sigma$ the mass in its cube. Removing parallel components and applying Cauchy--Schwarz to the two derivatives bounds $|z'|$ by $2\sqrt{S_0^2-r^2}\sqrt{1-h_0^2}$. Restoring the commutator gives $\eta+2\sqrt\sigma\,r h_0$. Average with first weight $\sqrt\sigma/(1+\sqrt\sigma)$. Cauchy--Schwarz and concavity give $|z'|\le kS_0+\eta D$, where
\[
\begin{aligned}
 k=k(D)&=\min\{D,2D/(1+\sqrt{D/B})\},\\
 D&=\sum_l f_l[(2l+2i+1)^3-(2l+1)^3],\\
 B&=\sum_l f_l[(2l+1)^3-(2l+1-2i)_+^3].
\end{aligned}
\]
Here $D,B$ bound the total strength of available centers and of those covering one failure. Indeed for a given failure site the incident strength is at most $B$. Thus the strength-weighted mean of $\sigma$ is at most $B/D$ after padding the strength to $D$ with zeros. The flow without drift is $z\mapsto\sin\min(\pi/2,\arcsin z+ks)$, which is 1-Lipschitz. Thus the drift costs at most $\eta sD$. For $m>0$ reduce the initial $z$ to $z_*=(z-\eta G/(2Fm))_+$ at cost at most $\eta G/2$ after multiplying by $Fm$. With $t=z_*/\sqrt{1-z_*^2}$ we have $m^2 t^2\le\sigma_v(1-m^2)$. Cap $z_*$ at $\cos\theta$ for saturation, $\theta=\min(\pi/2,ks)$. This gives the coefficient of $F$,
\[
 \sup_{t\ge0}
 \frac{\sqrt{\sigma_v}(t\cos\theta+\sin\theta)}
 {\sqrt{(1+t^2)(t^2+\sigma_v)}}+\eta sD.
\]
Use the limiting sine at zero mass. An arbitrary test returns to a regular one at cost one. On reaching an omitted term take $F=G=1$ and sum inside the diagonal element to retain a common distribution.

\paragraph{Summing the paths.}
To penalize paths reaching a distant boundary, weight each displacement by $e^{\lambda e\cdot v}$ in a unit direction $e$, with $\lambda=.12,.20$ on moving and stationary intervals respectively. Normalize on the radius-$i+b$ cube. Its mass $Z_{ib}$ is at most $(\sum_{j=-i-b}^{i+b} e^{j\lambda/\sqrt3})^3$ by concavity of the log sum in squared argument (product formula for hyperbolic sines). The normalized weights for each cube give a probability on its displacements. Use these probabilities for the exclusion matrix $\mathbf1_{|u+v|_\infty>a+b}$. On stationary intervals use $L^2$ throughout. On moving intervals, for edge $(a,i)$ use $L^2$ if both radii are below 13, $L^\infty$ if $i\ge13$, $L^1$ otherwise. For the matrix $N$ of allowed transitions use weighted row or column sums, or $\operatorname{Tr}[(N^*N)^j]^{1/(2j)}$, $j=2,3,4$ on $L^2$. Expand the exclusions around the cycle by inclusion and exclusion so each term factors into three axial counts. Round outer radii down to $1,\ldots,8,10,13,18$ for exclusions only. Coordinate quantiles move at most one per unit radius increase, so allowed events shrink.

\emph{Geometric sums.}
Here are finite prescriptions for the angular estimates. Denote the incoming and outgoing probabilities by $p,q$ and an upper bound on the indicated norm of $N$ by $H'$. For $i>13$ use $H'=1$, also at $i=13$ on moving intervals. Otherwise take the least of the cycle bounds and one. On moving intervals with $i<13$ and at least one large outer radius ($\ge13$), also minimize against the following bounds. For two large outer radii take the allowed probability. For large $b$ only, use the root mean square of the allowed row probabilities. Transpose for large $a$ only. These choices follow from the indicated norms and the probability normalization.

For a cycle sum over the $j$ incoming and $j$ outgoing displacements independently, multiplying the $2j$ edge indicators. For each subset in inclusion and exclusion require $|u_d+v_d|\le a+b$ on those edges, separately on each axis $d$. On a chain propagate counts indexed by the last coordinate and the sum of coordinates, on a cycle also retaining the first coordinate for closure. Multiply the three axial counts for the same subset before adding with signs. For row squares use two edges sharing one vertex. Expand the exponential of the total displacement in the tilt, for numerator and unrestricted denominator. Odd powers vanish in each component. Homogenize in squared direction cosines by powers of their sum, one. The largest coefficient ratio bounds the quotient. Use degree at least 24 in the squares and increase until twice the first omitted even term at the largest possible absolute exponent is below $10^{-15}$, with subsequent ratio at most $1/2$. Add $10^{-15}$ before taking roots, since the denominator exceeds the untilted mass. The absolute exponent for a cycle is at most $\sqrt3\lambda j(a+b+2i)$.

The available strength after arrival at $u$ is bounded by
\[
\begin{aligned}
 D(u)&=\sum_l f_l\left[(s_l+2i)^3-\prod_d(s_l+\ell_d)\right],\\
 s_l&=2l+1,\qquad \ell_d=\min(2a,2i,a+i-|u_d|).
\end{aligned}
\]
This subtracts the intersection with the predecessor's forbidden cube. For use below, bound $\|D(u)N\|_{2\to2}$ by $H'D_{\rm eff}$ on transitions with both norms $L^2$. Start at $D_{\rm eff}=D$. For $i\le6$ on stationary intervals include $\prod_d(1-\alpha\ell_d)^2$ at every incoming vertex of the cycle. In order of $i$ take $10^4\alpha=1282,505,270,166,110,78$. Check $\alpha D\le\sum_l f_l s_l^2$. Expansion gives $D(u)/D\le1-\alpha\sum\ell_d\le\prod_d(1-\alpha\ell_d)$. Multiply the resulting norm bound by $D/H'$ and minimize against $D$.

For $i\le6$ with $a,b<13$ on moving intervals, split $D$ into $l=1,2$ and $l\ge3$. In each part bound $D(u)/D$ by the ratio for the first radius of that part alone. Indeed for the extra deleted fraction, as a quotient of quadratics in $s_l$, the coefficient ratios in increasing powers are the product, the mean pair product and the mean of $\ell_d/(2i)$. These increase, hence so does the fraction. In the four-cycle bound the product of the two squared incoming ratios by the mean of their fourth powers, expanding each fourth power before axial summation. Multiply each norm by the corresponding part of $D$, add and divide by $H'$. Again cap by $D$.

\emph{Response at a given displacement.}
For $a\le5,i\le4,b\le6$ use the following additional bound. Start with $k(u)=k(D(u))$. For each gap radius $l\le9$ bound $2\sqrt\sigma/(1+\sqrt\sigma)$ by its tangent at $d^2$ with intercept $d(1+2d)/(1+d)^2$ and slope $1/[d(1+d)^2]$. Sum the intercepts over allowed centers and add the largest sum of slopes incident at one site. One way to choose the tangents starts with weight $10^8$ at each site of the current cube. At each allowed center take $d$ equal to the square root of the fraction of weight in its cube, rounded down to multiples of $1/4096$ with minimum $1/4096$. Round tangent coefficients up to multiples of $10^{-8}$. If $g_z$ is the incident slope sum at site $z$, update
\[
 w_z\gets 1+\left\lfloor w_z
 \left(\frac{\lfloor10^8g_z/\max g\rfloor}{10^8}\right)^2\right\rfloor .
\]
Use the least of 19 trials and the available count, just the count for $l>9$ or an empty list. Weight the result at each radius by $f_l$, sum and minimize $k(u)$ against this bound.

Use a common rate $k_0\ge\max_u k(u)$ and reductions $r_u=k(u)/k_0$. Take $k_0=k(D)$ on stationary intervals. On moving intervals one can minimize the integrated upper over $k_0/k(D)$ in $[.94,1.006]$ on the $10^{-6}$ grid, keeping only admissible trials. At angles $\theta=2\arctan(j/100)$, $j=0,6,14,24,37,54,74$, round $r_u\theta$ up to the next grid angle $2\arctan(n/400)$, including equality. For its cosine and sine $c,s$, use $y=0,1/256,\ldots,1$ with $ys\le c$. Put
\[
 A=\frac{(c-ys)^2}{(1+y^2)^3},\quad
 B_1=\frac{[cy^3+(1+2y^2)s]^2}{(1+y^2)^3}.
\]
The tangent $\sqrt A\,t+\sqrt{B_1}$ at $y$ majorizes $(ct+s)/\sqrt{1+t^2}$ since the latter is concave up to its maximum and then decreases. Cauchy--Schwarz bounds the squared response before drift by $B_1+\sigma_v A$.

Use Schur weights $w(v)>0$. For each $u,v$ one may use any convex combination of these pairs $A,B_1$. With $z$ running over sites of the current cube use
\[
\begin{aligned}
 M(u)&=\sum_v q(v)N(u,v)w(v)B_1\\
 &\quad+\max_z\sum_{|v-z|_\infty\le b}q(v)N(u,v)w(v)A,\\
 t_*&=\max_v\sum_u p(u)N(u,v)M(u)/w(v).
\end{aligned}
\]
Cauchy--Schwarz on each row followed by the column sum gives squared norm at most $t_*$. For a reproducible minimization bisect $t_*\in[0,1]$ to width $10^{-10}$, retaining the trivial norm bound one if needed. Feasibility at a trial value uses only linear inequalities. Require $w\ge1$, use nonnegative weights summing to $w(v)$ on the tangent choices for each pair, and impose the row inequality for every $z$ and the column inequality for every $v$. Only a feasible upper is needed. One can restrict to selected tangents first and verify the maxima by rectangular prefix sums.

For this test take the signed permutations of the ten unit rays along $(3,j,k)$, $0\le k\le j\le3$, dilated by $37/36$. Their convex hull covers the sphere. Indeed interpolate $(1,x,y)$ on the mesh of thirds on the cube face. Each coordinate variance is at most $1/36$, so the mean length increases by a factor at most $\sqrt{1+1/18}<37/36$. In $p,q$ use these rays in the numerators and the axial mass at the true tilt in the denominators, a lower bound by log concavity in squared components. With any fixed failure law the kernel in square-root probability coordinates is convex entrywise in the tilt. Thus the greatest vertex bound suffices.

Divide the norm bound by $H'$, clip to $[1/4,1]$, take running maxima and use one at $\pi/2$. Between adjacent knots $\theta_\pm$ use weights $\sin(\theta_+-\theta)/\sin(\theta_+-\theta_-)$ and its reflection. They reproduce sine and cosine and majorize the corresponding weights at reduced angles because $\sin(rx)/\sin(r\Delta)\le\sin x/\sin\Delta$ for $0<r\le1$, $0\le x\le\Delta\le\pi/2$. The case $r=0$ follows by continuity. Use the constant upper one past $\pi/2$.

One can also use a common angle. Write $H'$ for the norm bound on $N$. For an outgoing $L^2$ vector of norm one, $P_0$ an upper bound on the tilted probability of covering one site, the norm of the response for an affine majorant $A+B'\sqrt{\sigma_v}$ with nonnegative coefficients is at most $A H'+B'\sqrt{P_0}$ by Cauchy--Schwarz. Use the least concave majorant in $\sqrt{\sigma_v}$, taking right endpoints on 2048 equal cells, at angles $2\arctan(j/100)$ for $j=0,3,7,12,18,26,36,49,64,81,100$.

At each grid point solve
$\cos\theta(\sigma_v-t^4)=\sin\theta\,t(1+\sigma_v+2t^2)$
by bisection on $[0,1]$. The difference of the two sides decreases through zero at the maximum. Use the limiting values at zero mass or $\theta=\pi/2$. Assign upper values to the left endpoints, repeat the last at one and remove increases in consecutive slopes.

For the outgoing cube of radius $b$ we can use
\[
 P_0=\left[\frac{1-e^{-(2b+1)\lambda/\sqrt3}}
 {1-e^{-(2b+2i+1)\lambda/\sqrt3}}\right]^3 .
\]
Put the site at the extreme in each tilt direction and use concavity of the log ratio in the absolute tilt component. Use the largest true $b$ in each group or count the incidence directly. Write $w$ for an outgoing envelope, $L=Nw$, with tilted probabilities understood. In the affine estimate evaluate the concave envelope at $\min(1,\sqrt{P_0}/H')$ and multiply by $H'$. For $\|w\|_\infty\le1$ replace this argument by $\min(1,\sqrt{P_0/H'})$, since the slope term costs at most $\sqrt{P_0 L}$ pointwise. At a transition into $L^1$ with norm bound $H_1$, retain the simultaneous $L^2$ bound $\min(H_2,\sqrt{H_1})$, where $H_2$ is the cycle bound. Indeed $L\le1$ and either norm admits the same scalar multiplier since $H_1\le H_2$. Thus when the outgoing budget is in $L^1$, use $H'=1$ and multiply $\sqrt{P_0}$ by the largest ratio $\min(H_2/H_1,1/\sqrt{H_1})$ at the next step.

For $L^2$ at both ends we can retain the actual available strength bound $D(u)$ inside the incoming norm. Let $D_{\rm eff}H'$ bound the norm of $D(u)N$. Set $b_*=\min(1/2,\sqrt{P_0}/(\sqrt{P_0}+H'))$, $\Theta=\min(\pi/2,s k(D_{\rm eff}))$. A second upper bound before drift is
\[
 \frac{H'}2\big[\sin\Theta+\cos\big((\arccos(2b_*)-\Theta)_+\big)\big],
\]
where the positive part applies to the angle. To see this put $y=m z_*$ after capping. Since $m^2+z_*^2\le1$, the diagonal costs at most $y\cos\theta+\frac12(1+\sqrt{1-4y^2})\sin\theta$, continued constantly past its maximum at $y=\cos\theta/2$. The continuation is concave and increasing in $y$. Under $Nw/L$, the mean of $y$ is at most $\sqrt{P_0}/(\sqrt{P_0}+L)$ since $y\le pr/\sqrt{p^2+r^2}$ with $p=\sqrt{1-q^2}$, $r=q\sqrt{\sigma_v}$. Indeed this quotient is concave in $r$, whose mean is at most $q\sqrt{P_0}/L$, and maximizing over $q$ gives the stated result.

For the incoming norm let $T$ be four times the square of this upper mean capped at $\cos\theta/2$, $U=\sin^2\theta$. Twice the scalar bound is $\sqrt U+\sqrt{F(T,1-U)}$, where
\[
 F(x,y)=(\sqrt{xy}+\sqrt{(1-x)(1-y)})^2
\]
is jointly concave by its Hessian. Use the measure $L^2 du/H'^2$, adding missing mass at $T=U=0$. By the triangle inequality and Jensen the same expression with mean arguments bounds twice the normalized norm. These means satisfy $\bar T\le4b_*^2$, $\bar U\le\sin^2\Theta$ by concavity in $L^2$ of $L^2/(\sqrt{P_0}+L)^2$ and in $D^2$ of $\sin^2\theta$. This proves the bound by monotonicity of the continuation. We account for the drift separately below. For arbitrary tests raise $b_*$ to at least $1/4$.

To sum over all path lengths we seek an exponential bound in preparation time. Factoring out $e^{\rho t}$ weights each gap with $e^{-\rho s}ds$. Normalize this weight to $\rho e^{-\rho s}ds$. For a sine interpolant $h$ in the angle, continued by one beyond $\pi/2$, let $J_j$ be the right derivative minus the left at each positive knot $\theta_j$, including $\pi/2$. At angular rate $k$, with $x=k/\rho>0$, the mean is
\[
 \frac{h(0)+x h'(0+)+x\sum_j J_j e^{-\theta_j/x}
       +x^2 e^{-\pi/(2x)}}{1+x^2}.
\]
Indeed $h''+h$ consists of the jumps times delta functions and the indicator of angles above $\pi/2$. At $x=0$ use $h(0)$. Call the resulting bound $C_{aib}$, allowing fourfold weight for arbitrary tests (add $2\eta$ to the regular response and include a floor of $1/4$ for the undiscounted transition). Choose positive weights satisfying
\[
 W_{ai}\ge e^{\sqrt3\lambda i},\quad
 \sum_b 2f_b Z_{ib} C_{aib} W_{ib}\le\rho W_{ai}.
\]
The continuation sum in time $t$ is then $\le W_{ai}e^{\rho t}$. Indeed conditioning on $s\le t$ lowers the mean of the nondecreasing response before interpolation. After division by $e^{\rho t}$, induction on length bounds departures by $(1-e^{-\rho t}) W_{ai}$, leaving room for stopping even at equality. Across intervals use undiscounted transitions.

\emph{Numerical row test.}
For clarity we specify how to form and check the entries. At $L^2$ transitions the second, clipped cosine bound divided by $H'$ has exponential mean
\[
 \frac{2b_*+x(1+\sqrt{1-4b_*^2})+
 x^2(e^{-\pi/(2x)}+e^{-\arccos(2b_*)/x})}{2(1+x^2)}
\]
with $x=k(D_{\rm eff})/\rho$ and $b_*$ raised to at least $1/4$. This follows by integrating each sinusoid up to its maximum. For the other bounds use the sine interpolation formula with $x=k(D)/\rho$ or $k_0/\rho$ as appropriate, raising normalized knot values to at least $1/4$. The drift estimate must hold for whichever of these means is smallest.

Let $\kappa$ be the angular rate $k(D)$, $k_0$ or $k(D_{\rm eff})$ of the chosen comparison. Put $d=D_{\rm eff}$, taking $d=D$ when the improvement is unavailable. Before interpolation we may cap the scalar response including drift at one since $m,z\le1$. This preserves monotonicity. All three comparisons use the unit bound from $s_*=\pi/(2\kappa)$ onward, even if some individual displacements have smaller angles. Up to $s_*$ the drift kernel is bounded by $\eta sD(u)N$. Thus after division by $H'$ its exponential mean costs at most
\[
 \eta d\int_0^{s_*}\rho s e^{-\rho s}\,ds
 \le\min\{\eta d/\rho,\eta d s_*/e\},
\]
using $\rho s e^{-\rho s}\le1/e$. For $d>0$ we have $\kappa\ge .94 k(d)$ by monotonicity of $k$ and the allowed range of $k_0$. With $p_d=\min(1,\sqrt{B/d})$ the second bound is therefore at most
\[
 \frac{\eta\pi(1+p_d)}{4\cdot .94\,e\,p_d}
 \le .00063\max(1,\sqrt{D/B}).
\]
For $d=0$ the drift vanishes.

Take the least of the applicable means. On moving intervals add the Jacobi error and the drift,
\[
 .0016+\min\{.00063\max(1,\sqrt{D/B}),.0008D_{\rm eff}/\rho\},
\]
using $D$ when the improvement is unavailable. Multiply by $H'$ to obtain $C_{aib}$. Group $a,b$ by the eleven lower endpoints specified above. In $P_0$ use the largest true $b$ of the group, and in $Z_{ib},f_b,W_{ib}$ keep the actual radius. Drop the predecessor for $i>13$. This gives $13\cdot11+22=165$ continuation rows per bin. Add 35 first rows
\[
 U_i\ge e^{\sqrt3\lambda i},\qquad
 \rho U_i\ge\sum_b 2f_b Z_{ib} W_{ib} .
\]

Write $MW$ for the continuation sums. For fixed $\rho$ the entire test including upper bounds on weights and initial sums is linear. Thus one can find positive weights by feasibility and bisect in the integer $\rho$ for the moving bins. For monotonicity in this search retain a passing matrix at any larger rate, since it bounds the mean of the original nondecreasing response at that rate. The interpolant itself need not be monotone.

For the stationary intervals start with all weights equal to one and $\rho=105000000$. In each of 25 rounds apply $M/\rho$ six times including first rows, rescaling to meet the lower bounds after each step. Average $\rho$ with the last quotient at $(1,3)$, rounding up to an integer. In the stationary test below we retain all 200 weights, including the 35 first rows, from the last rescaling at $\rho=104432865$ and increase the rate by 100 for the final check.

For moving bins start with $W=1$, $\rho=8\cdot10^8$. Iterate 14 times, normalizing $MW$ at $(1,3)$ and averaging $\rho$ with that quotient. Rescale to meet the lower bounds. Proposals may be interpolated linearly between bins $0,16,\ldots,240,255$ of each rank. Check every bin separately, increasing the proposed rate to cover all quotients. In these bins only, set each $U_i$ to the larger of its two lower bounds at the final bin rate.

For numerical enclosure one can round weights up on a $10^{-18}$ grid and bound all elementary functions by interval arithmetic with at least 38 decimal places, refining as necessary. For example for $0\le t<105$ enclose $e^{-t}$ between $(1-t/2^{50})^{2^{50}}$ and $(1+t/2^{50})^{-2^{50}}$, and use $[0,10^{-38}]$ above.

Here are check values for one set of upper bounds. At stationary rate $104432965$ the largest row quotient rounded up is $104432865$ (first row $i=1$, $U_1\simeq8.601818079$), hence the maximum divided by the rate is below $.999999044$. Continuation quotients are below $104432861$, largest at $i=44$. In moving bins the largest ratio $(MW)_{ai}/(\rho W_{ai})$ is below $.99997145$, at bin 1985, $(a,i)=(1,2)$, $W_{ai}\simeq10.92997996$, $\rho=146590473$. The least absolute margin exceeds $4153$ at bin 958, $(a,i)=(10,2)$, $\rho=116059257$. The first rows have ratio at most one by construction. Upper sums of the moving rates over each 256-bin block are
\[
 \begin{array}{c|rr}
 j&q=0&q=1\\\hline
 0&59645311750&59645311750\\
 1&47748356188&52673378799\\
 2&39042637136&47292359023\\
 3&30106543396&37350831249
 \end{array}
\]
Thus the sum is at most $373504729291$, giving $I_m=373504729291/4096$ as an upper bound on the integral. All moving weights lie between $1$ and $789791$. The stationary and moving initial sums $2\sum_i f_i e^{\sqrt3\lambda i} U_i/\rho$ are at most $.047929,.186110$ respectively. Direction averaging gives $\sinh(\lambda r)/(\lambda r)$ at distance $r$. Absorb the radial factor by reducing $\lambda$ to $.1997$ on stationary intervals and $.11984$ on moving intervals.

At a change between moving intervals the ratio of the new to the old weight is at most $789791$. Including the factor four for an arbitrary test costs at most $\log(4\cdot789791)<16$ in the exponent. With the two changes of $\lambda$ we obtain the distances
\[
\begin{aligned}
 L_s&=\lceil104432965/.3994\rceil=261474625,\\
 L_m&=20000+\lceil(I_m+16\cdot2048)/.11984\rceil\\
    &=761205298 .
\end{aligned}
\]
For the prefactor we round the two initial sums up to $.075$ and $.195$, respectively. For $j=1,2$ input balls of radius $\le3465$, the tail at excess $b$ is at most $j^2 E e^{-.11984 b}$, ${E=1.07\cdot10^9}$. Indeed integrating the first tilted displacement over enclosing unit cells and using $\sinh x/x\ge e^x/(1+2x)$ gives the prefactor
$12.6j(3465+78)e^{2\lambda}B_0[1+6930j\lambda+2\lambda/(e(\lambda-\lambda'))]/\lambda^2<j^2 E$,
with $B_0=.075,.195$ and $\lambda'=.1997,.11984$ respectively.

On the test torus of side $m=5\times10^{26}$, restart at each change of tilt with an arbitrary test to avoid comparing different displacement norms. For one tilt and arbitrary support, restricting the evolution at extra distance $x$ costs at most $10^{100}e^{-.11984x}$ on the test torus. Count at most $m^3$ starting sites and $89^3$ first offsets per radius, allowing $2000 e^{77\lambda'}$ for radial averaging and the last cube. Telescope these restrictions at integer $x$ through $m$ for each of at most three segments, enlarging the support after each. In comparing full and restricted evolutions the terms with $\sum x\le10000+b$ cancel if we allow $10000+b$ extra sites. The rest cost at most $2(1+m)^3 10^{303}e^{-.11984(10000+b)}<10^{-135}e^{-.11984 b}$.

\paragraph{Longer steps in the preparation.}
The short steps account for most of the spreading. We now bound the integrated strength per center of the longer steps, where the decay of the resolvent columns compensates for the larger radii.
The sign in the Kato generator need not cost a third resolvent. For assignments $a,b$ with the same local tangent $Y$, put
$M=\int R_b Y R_a\,d\omega/(2\pi)$.
Then $S_b M+M S_a=0$. Like spectral signs give zero by closing the contour away from both poles, and opposite signs have zero sign sum. Thus we can change the two columns $D R$ and $R D$ in turn in $D Q(Y) S D$, placing the sign on the unchanged column. The cross terms sum to $-D_b(S_b M+M S_a)D_a$. Apply the common row mask $B$ last. Each bound then uses only the inner cut.

Take the Kato steps from 44 through $48,52,56$, then directly to 110. At each step use the column bound at the inner cut. Summing against the 2048 tangent bounds with weight $1/4096$ gives respectively $(423,132,43,15)10^{-9}$. The last estimate applies for any outer cut through 136. Extend the phase from 42 through 60 to 110. We now take both terms through the cube radii
\[
 136,160,200,260,325,460,650,950,1300,1660,2000 .
\]
The intermediate cuts let us charge each small increment only for the distance it can reach.

For the phase and the remaining Kato steps use
Eq.~\eqref{eq:mat-jets} with $x=.5176$, $d=64\cdot19^3$,
$h=\sum_{n>0}h_n t^n$, $V=(1-\sum_{n>0}a_n t^n)^{-1}$
and $W_y=1+hV/y$. Write $L_i$ for Eq.~\eqref{eq:mat-chord}
at distance $19r-i$ from inner cut $r$. The integrated bounds are
\[
\begin{aligned}
 K_r&=\frac{4d\sqrt3}{x}\big[L_9(V)+2L_9(W_x)/x\big],\\
 C_r&=\frac{14400d}{x^3}L_{37}(W_{.164}V^2)
 L_{37}(W_{.164}V^4).
\end{aligned}
\]
After extracting $(x^2+\omega^2)^{-1/2}$, use $V$ for one
$\mathrm R'$ end and $W_x$ for two by retaining both exterior inverses
at positive orders. The sign integral gives $W_{.164}$.
For $K_r$ use edge speed 32 for half the time and lift factor $1/4$.
For $C_r$ the identity part of $P$ drops out since the masked commutator trace is real by particle--hole symmetry and imaginary by adjunction. Cycling the sign term gives, up to sign,
$\operatorname{Tr} f^2Y_1 R_u S R_v Y_2 R_v B R_u/4$ and its alternating partner.
Cut the trace at the changed tangent, sign or one of four
resolvents. The two paths from the weighted insertion have at most
two and four resolvents in increasing order, including those from the
resolvent identity. Each frequency pair integrates to $1/(2x)$.
Allow $1/x$ for an extra inverse, three axes, change factor two,
tangent norms 40 and both orders with the phase half.

For each outer cut $r$ let $j=\lceil\sqrt3 r\rceil$ and let $\eta_j$ bound the added strength per center at this radius. For the phase steps ending at 60 and 110, the respective contributions to $\int\eta_j\,ds$ are below $4.7\cdot10^{-8}$ and $2.1\cdot10^{-12}$. From 110 onwards use $K_r+C_r$ for the step \emph{starting} at $r$. Also $K_{2000}+C_{2000}<10^{-60}$. For $\mu=.008$ and
\[
 dJ=\sum_j e^{2\mu j}P_j^2\eta_j\,ds,\quad
 P_j=1+(j-104)_+/614,
\]
we have $\int dJ\le3.09\cdot10^{-6}$ overall and
$2.5\cdot10^{-7}$ on the stationary half from curvature alone.

Even these small terms can reach many centers. We allow an extra distance that depends on how much short evolution separates successive insertions. Let $L$ denote the accumulated short distance and put $T'=610\cdot10^{-9}$. Starting at $X=Q_0=0$, solve
\[
 T' dQ_0=X\,dL+614\,dJ,\qquad dX=dJ-X\,dQ_0 .
\]
At any endpoint, integrating $d(e^{Q_0}X)=e^{Q_0}dJ$ and then $d e^{Q_0}$ gives
$\int e^{-\Delta Q_0}(\Delta L+614)dJ\le T'$, with differences taken to that endpoint.

For a contraction initially in a ball of radius $R$ about the origin, let $F$ bound its evolved commutator norm with any unit test in a radius-$i$ ball about $y$, divided by
\[
 P_i e^{\mu(R+i+L)+Q_0+2\cdot10^{-6}L}
 \sum_{v\in m\mathbb Z^3} e^{-\mu|y-v|}.
\]
Use even initial operators, adjoining a spectator Majorana for odd ones. Take $i=0$ and all the radii $j$ above. The periodic sum lets us bound each displacement by a directional exponential on the covering space, by convexity of distance.

Evolve the test backwards by the short evolution over $t=\Delta L$. In Jacobi's identity sum centers through $i+t+255+j$ directly. The tilted count in a radius-$r$ ball is at most $6.3(r+1)e^{\mu(r+2)}/\mu^2$ by integration over unit cells. Since $t+256+i+j\le(t+614)P_iP_j$, this costs at most $12.6 e^{257\mu} T' F/\mu^2$.

For farther centers absorb the commutator with the evolving commutator into unitary evolution. In the remaining term commute the short test with the exterior sum before taking norms. Restrict the short evolution to radius $i+t+460$, then increase the radius in steps of 30. For the first restriction the last displacement to the extra ball costs $4E\cdot6.3(j+78)e^{.22-.11984\cdot255}\eta_j/.11^2$. To bound the outer commutator, trace out the resulting support of radius $r=i+t+460+2j$ in disjoint cubes of side 119, each of radius at most 104. The tilted count of cubes is at most $6.3(r+208)e^{\mu(r+312)}/(119^3\mu^2)$. Here
$6.3(j+78)e^{.22}(r+208)/.11^2\le700000(t+614)P_i P_j^2$.

The $l$th enlargement, $l\ge1$, carries the short tail at $460+30(l-1)$ and reaches an annulus of thickened width $\le237l$. Bound the three radial factors by
\[
 (t+11065+30l)^3e^{-2\cdot10^{-6}t}
 \le 1.6\cdot10^{11}(t+614)e^{90l/11065}.
\]
The first restriction costs $460+312+104=876$ in the exponential weight, including the test cube of radius 104. Each enlargement adds 30. With $\ell=.11984$ and $a=90/11065$ the ratio of successive exponential weights is $e^{a+30(\mu-\ell)}$. Summing with the annular factor $l$ gives
\[
 J_*=\frac{e^{906\mu-460\ell+a}}{(1-e^{a+30(\mu-\ell)})^2}.
\]
For the initial commutator we use the same enlarged weights on differences of restrictions. For each exterior commutator the block traces cost twice the inner norm times the sum of block influences. Each later difference costs twice the preceding short tail. The initial, direct and exterior bounds are respectively
\[
\begin{aligned}
 &2e^{460\mu}+4EJ_*,\qquad 12.6 e^{257\mu}T'F/\mu^2,\\
 &\frac{8FE\,6.3T'}{119^3\mu^2}
 \Big[700000 e^{876\mu-255\ell}
 +4\pi\cdot237\cdot1.6\cdot10^{11}J_*\Big].
\end{aligned}
\]
At $F=10000$ they are below $79.3,9385,129$. Their sum is below 9600, so the normalized commutator cannot first reach 10000 at any endpoint.

The tail on the defining torus at excess $b$ is below $10^{104}e^{-\mu(b-6930)}$. Restarting $X$ at zero changes it by at most $T'/(614+\Delta L)$, adding less than 17 to $Q_0$ per switch. For $I=\int dJ$, integrate $d\log(1-614X/T')$ and apply Cauchy--Schwarz to bound $\int XdL/T'$ by $\sqrt{(307I/T')^2+LI/T'}-307I/T'$. Combining moving intervals gives fewer than $9.56\cdot10^6$ extra sites.

For the very long steps the spatial exponential weight would cost too much. We treat them as rare insertions, taking differences through six more cubes up to radius 635000 before restoring the full generator. In the following table $10^{-d}$ bounds the integrated error per center at the inner radius $r$. For larger radii $r$ divide $p$th axial differences by the $p$th power of a chord $\ge.99999(17r-64)$. At $t=1/(2.3p)$ put $a_1=2.605t$, $U=5t/[2(1-5t)]$. The positive orders in $e^{-1/u}$ after composition are bounded by $Z=.55a_1+\sum_{l=2}^p(2la_1/e)^l$ by the first derivative and Cauchy's bound maximizing $u^{-l}e^{-1/(2u)}$. For the Wilson matrix use $(1+w)/\sqrt{1-2w-w^2}-1<1$ at $w=e^{.2}-1$. The varying part is bounded by $2U+(.231+U)3Z/(.27-2Z)<.05$, giving resolvent bound $2/\sqrt{.164^2+\omega^2}$ and $10^{30}p![2.3p/(.99999(17r-64))]^p<10^{-d}$ including ranks and tangents. We use the following radii, orders and exponents.
\[
\begin{array}{c|rrr}
r&4850&11000&50000\\
p&115&173&370\\
d&67&117&282\\ \hline
r&180000&400000&635000\\
p&700&1040&1310\\
d&570&870&1100
\end{array}
\]

In the Duhamel series telescope restrictions between insertions with buffers $54000+2000l$, $l\ge0$. Weight extra distance $b$ by $e^{.0008b}$. The first restriction costs $e^{.0008\cdot54000}$. Each further difference costs at most twice the preceding tail times the new weight, giving a summed weighted norm below $10^{19}$ per interval. Stop at $2.8\cdot10^6$ extra sites, counting twice the outer Euclidean radius per insertion. Until then there are fewer than $10^{30}$ possible centers at each insertion. Allowing for the commutator and the two ends of each difference, the ratio of successive bounds is at most $\sum_r10^{51-d} e^{.0016\cdot1.733r_{\rm next}}<.02$ over the first six increments. The stopped terms contribute below $10^{41}e^{-2240}$ and the last difference $2m^3\,10^{-1100}$. Including the initial radius of the factors that spread gives
\[
 L_s+L_m+(9.56+2.8+1.82)10^6
 =1036859923<H_{\rm ang}.
\]
The unrotated ends lie well inside this ball. Partial trace at most doubles the restriction error, leaving $<10^{-740}\delta$ per density. This proves Eq.~\eqref{eq:prop-halo} by Eqs.~\eqref{eq:mat-strength} and~\eqref{eq:mat-attenuation}. For later use, let $O$ be a contraction at one site $y$ and $O'$ its image under the unaveraged unitary preparation at fixed flags. The same argument gives
\begin{equation}
 \|O'-\mathbb E_{\{y\}[1.2\cdot10^9]} O'\|<10^{-600}.
 \label{eq:prop-onesite}
\end{equation}
This holds also on side $10^{62}$ by deleting centers beyond $\Delta_H$ by Eq.~\eqref{eq:mat-delete} and lifting the remaining patch from side $m$.

\paragraph{Speed of the auxiliary fields.}
At fixed register flags the prepared densities have a small tail beyond $H_{\rm ang}$. We now use this result to bound propagation in physical time at identity links. The radius alone overestimates the speed. Two densities can overlap after preparation even when the original terms commute, and a common unitary preserves that commutator. Use the localized densities of Eq.~\eqref{eq:prop-halo} one generation at a time at fixed flags, allowing arbitrary center deletions. Put $H=H_{\rm ang}$, $S=2H+1$, $\varepsilon=10^{-8}$. For centers farther apart than $.120S>178\cdot10^6$ the bare restrictions are disjoint. Before averaging, a common preparation therefore gives commuting images at each symmetry sample. The coarse kinetic term is unchanged. Equation~\eqref{eq:mat-delete} allows this common preparation in one chart for separations $\le2H$, leaving commutator norm $<.0001$ after dividing each term by $a_*$. Averaging compresses to constants in the sample variable. As with register projection we must bound the loss of commutativity. For unit input with compressed image norms $p,q$, the commutator expectation is bounded in modulus by both $2pq$ and $.0001+2\sqrt{(1-p^2)(1-q^2)}$, hence by $1.0001$.

The deletion expansion now uses balls instead of cubes, extracting $2a_*$ per step. Divide displacements by $S$ and surround them by cells of side $1/S$ in the unit ball. Consecutive displacements $x,y$ in these cells satisfy $|x+y|>1-\varepsilon$ by midpoint rounding. At $r=|x|$ ball intersection bounds the available volume by $\pi(r-r^3/12)+4\pi\varepsilon$. The near volume is $\le N_0=4\pi(.120+\varepsilon)^3/3$.

Only the part of a regular test that retains its original form can use this saving at the next step. Evolve a regular test $B$ backwards over a time gap $b$ and split $B(b)=zB+[B(b)-zB]$, $z\ge0$. The bracket costs its norm times a regular continuation. At a distant step Jacobi moves $B$ onto the new term since the remaining evolution misses $B$, giving factor $.50005z$ for an arbitrary test at the next step. For a near step or an arbitrary initial test use a regular continuation at cost one. Put
\[
\begin{aligned}
 t_0&=2.085,\quad C=29.28,\quad \rho=t_0 C a_* H^3,\\
 d&=\frac{8[3.1416(r-r^3/12)+.0006]}{Ct_0}<.4,\quad D=\rho d,\\
 J_0&=a_* S^3(.00015+1.001N_0).
\end{aligned}
\]
To bound the bracket, lift overlapping distant terms to common samples, keeping near and disjoint terms constant. The overlapping sum has norm $\le D$ and half its commutator with lifted $B$ has norm $\le J_0$. Let $\Pi$ project onto constants in the sample variable. Averaging the lifted generator with its conjugate by $2\Pi-I$ leaves this subspace invariant and acts there by the true generator. In the frame of the disjoint sum and half the overlapping sum the test moves by at most $J_0 b$. The unitary from the reflected half has length $\le Db/2$. For this remaining motion dilate the initial $B$ to the involution with diagonal blocks $B,-B$ and off-diagonal blocks $\sqrt{1-B^2}$. Act on both copies with the same unitary. Its image on a unit vector turns through angle $\le Db$, so for $Db\le\pi$,
\[
 \|B(b)-zB\|\le1.00001\sqrt{1+z^2-2z\cos(Db)}+J_0 b .
\]
Set $g=5/8$, $k=\sqrt{1-g^2}$, $\alpha=\arccos g$. Take $z=\cos(Db)-g\sin(Db)/k$ up to $Db=\alpha$, then use regular cost one. Averaging gaps at rate $\rho$ gives regular and arbitrary coefficients $(v,w)/(1+d^2)$ with
\[
\begin{aligned}
 E_d&=e^{-\alpha/d},\\
 v&=d[1/k+(d-g/k)E_d]+.001140,\\
 w&=.50005[1+d(E_d-g)/k].
\end{aligned}
\]
The first numerator includes $(1+d^2)(10^{-5}+J_0/\rho)<.001140$.

\paragraph{Numerical test for the speed.}
To sum the paths we need positive upper bounds for both kinds of test, now depending on the last displacement. Choose any third axis and weight displacements by $e^{t_0 y_3}$. Set $u=x_3/r$, $\Lambda=.99999t_0 C/16$, $Kf(x)=\int_{|y|\le1,|x+y|>1} f(y)\,d^3y$. For regular and arbitrary tests use polynomials $10^{-5}<V,W<2$ on $0\le r\le1$, $|u|\le1$ satisfying
\[
\begin{aligned}
 \Lambda e^{-t_0ru}W&>KV+10^{-6},\\
 \Lambda e^{-t_0ru}V&>\frac{v KV+w KW}{1+d^2}+79\cdot10^{-6}.
\end{aligned}
\]
The factors $e^{-t_0ru}$ cancel the spatial weight on entering a new cell. The first inequality sends an arbitrary test to a regular one. The second sums both continuations of a regular test. The cell shell adds at most $24\pi\varepsilon$ and the near ball adds $4\pi\int_0^{.120+\varepsilon}\bar V(r)r^2dr$ in the second row, with $\bar V$ the angular average. Both fit the margins. Integrating over cells before summation gives ratio $\le(2a_*/\rho)S^3(1+\varepsilon)\Lambda<.999999$.

We verify the two inequalities on the full ball by reducing them to polynomial inequalities with rational coefficients. Write
\[
 F(r,u)=10^{-11}\sum_{i=0}^{16}\sum_{j=0}^{11}
 F_{ij}r^iP_j(u),\qquad F=V,W,
\]
where $P_j$ is the Legendre polynomial with $P_j(1)=1$. The coefficients are given in Table~\ref{tab:prop-speed}. The direction at $r=0$ can be chosen arbitrarily. By the addition theorem, $K$ maps each basis function to
\[
 2\pi P_j(u)\int_{1-r}^1 s^{i+2}
 \int_{(1-r^2-s^2)/(2rs)}^1 P_j(z)\,dz\,ds .
\]
Expanding and integrating gives a polynomial in $r$ times $P_j(u)$, since $i\ge j-1$ on the support. For example, $K1=\pi(r-r^3/12)$. Once positivity of $V,W$ is checked, replacing the prefactor $\pi$ by $3.1416$ bounds both integrals from above.

\begin{table*}[p]
\caption{\label{tab:prop-speed}Integer coefficients of the two polynomials bounding the propagation speed. Each block gives six consecutive angular orders. Blank entries and omitted rows vanish.}
\centering
\footnotesize
\setlength{\tabcolsep}{2pt}
\renewcommand{\arraystretch}{.835}
\begin{tabular*}{\textwidth}{@{\extracolsep{\fill}}rrrrrrr@{}}
\hline
$V$, $i$ & $j=0$ & $j=1$ & $j=2$ & $j=3$ & $j=4$ & $j=5$\\ \hline
$0$ & $4052589$ & $11$ &  &  &  & \\[-1.28pt]
$1$ & $10894032212$ & $13169543988$ & $3278664980$ &  &  & \\[-1.28pt]
$2$ & $9280212787$ & $18286080244$ & $10522525013$ & $2020877861$ &  & \\[-1.28pt]
$3$ & $933825206$ & $6759513051$ & $9436576077$ & $4527871426$ & $-124773320083$ & \\[-1.28pt]
$4$ & $-502731493$ & $-481773166$ & $2156543316$ & $3105420479$ & $3876000553784$ & $-36016743452$\\[-1.28pt]
$5$ & $-6842069728$ & $-9272407915$ & $-2852845715$ & $469099430$ & $-56187906949128$ & $822671766159$\\[-1.28pt]
$6$ & $60222540442$ & $73338522396$ & $15133836342$ & $-2078553813$ & $487065889461947$ & $-8974237691565$\\[-1.28pt]
$7$ & $-312387374774$ & $-365773651026$ & $-62515867087$ & $14904031240$ & $-2781662521738772$ & $59396176671828$\\[-1.28pt]
$8$ & $1084421551062$ & $1215898786516$ & $150977647462$ & $-73529585631$ & $11016679970970842$ & $-261143349662480$\\[-1.28pt]
$9$ & $-2534046852453$ & $-2666431580357$ & $-131100501124$ & $244201761673$ & $-31134448645943264$ & $798347373693426$\\[-1.28pt]
$10$ & $4090484905213$ & $3937474997124$ & $-255296755613$ & $-540852271791$ & $63673472751320528$ & $-1736256718316791$\\[-1.28pt]
$11$ & $-4612711406217$ & $-3892858390753$ & $987619755528$ & $825929824804$ & $-94433069516666320$ & $2705780866145446$\\[-1.28pt]
$12$ & $3599594171014$ & $2440563433837$ & $-1537428508159$ & $-879597851633$ & $100537698056792128$ & $-3000660211561346$\\[-1.28pt]
$13$ & $-1875546567199$ & $-798560483148$ & $1410403726976$ & $644699088205$ & $-74853404422730288$ & $2311820406332132$\\[-1.28pt]
$14$ & $602964488933$ & $-5912791556$ & $-792538745970$ & $-310946998306$ & $36985421848634912$ & $-1176001263502687$\\[-1.28pt]
$15$ & $-100119251795$ & $95523771608$ & $253858185736$ & $89018537896$ & $-10891697192346616$ & $355099808162179$\\[-1.28pt]
$16$ & $4922777923$ & $-22624118594$ & $-35685176631$ & $-11474115329$ & $1446383406587209$ & $-48194862262682$\\
\hline
$V$, $i$ & $j=6$ & $j=7$ & $j=8$ & $j=9$ & $j=10$ & $j=11$\\ \hline
$5$ & $83727838854$ &  &  &  &  & \\[-1.28pt]
$6$ & $-1789661526347$ & $17302209144$ &  &  &  & \\[-1.28pt]
$7$ & $17019697060068$ & $-291237642995$ & $-3676584142$ &  &  & \\[-1.28pt]
$8$ & $-94777473572353$ & $2190197302437$ & $54455578346$ & $-649855220$ &  & \\[-1.28pt]
$9$ & $343065382205776$ & $-9633879687958$ & $-349342873879$ & $7609525403$ & $-3541527$ & \\[-1.28pt]
$10$ & $-847713905662007$ & $27372757136938$ & $1278175516774$ & $-38469527996$ & $23074966$ & $1914195$\\[-1.28pt]
$11$ & $1460417842449589$ & $-52435949468245$ & $-2945646078132$ & $109688719649$ & $-57754939$ & $-14967756$\\[-1.28pt]
$12$ & $-1756225511599431$ & $68573585043174$ & $4441698903951$ & $-192985549952$ & $63228466$ & $48190562$\\[-1.28pt]
$13$ & $1446638291811820$ & $-60472546444254$ & $-4388490236483$ & $214631187184$ & $-11499824$ & $-81827986$\\[-1.28pt]
$14$ & $-778414612854970$ & $34437090864557$ & $2743032180934$ & $-147431387050$ & $-38741397$ & $77377012$\\[-1.28pt]
$15$ & $246572253202491$ & $-11443837820229$ & $-985350595766$ & $57219225306$ & $34362687$ & $-38665456$\\[-1.28pt]
$16$ & $-34875913906679$ & $1686536361058$ & $155146611924$ & $-9612044444$ & $-9096241$ & $7982658$\\
\hline
$W$, $i$ & $j=0$ & $j=1$ & $j=2$ & $j=3$ & $j=4$ & $j=5$\\ \hline
$0$ & $3000000$ &  &  &  &  & \\[-1.28pt]
$1$ & $17826271282$ & $21548876165$ & $5367122005$ &  &  & \\[-1.28pt]
$2$ & $5018698392$ & $17540329130$ & $14043488443$ & $3270056603$ &  & \\[-1.28pt]
$3$ & $1923150262$ & $5041862554$ & $8412816628$ & $5496173484$ & $-201369617892$ & \\[-1.28pt]
$4$ & $706607689$ & $1591171583$ & $1878286939$ & $2580371750$ & $6277516336812$ & $-57462804680$\\[-1.28pt]
$5$ & $492241555$ & $1106329873$ & $964955476$ & $599922937$ & $-91125398066465$ & $1319276761379$\\[-1.28pt]
$6$ & $289499403$ & $674675466$ & $687805102$ & $412893398$ & $790411167201583$ & $-14419623007658$\\[-1.28pt]
$7$ & $-3583124$ & $56452481$ & $166698077$ & $208062405$ & $-4515777951728358$ & $95522350212873$\\[-1.28pt]
$8$ & $396152519$ & $807565942$ & $609246854$ & $207918214$ & $17889050031756746$ & $-420205109175263$\\[-1.28pt]
$9$ & $-1120162240$ & $-2240255589$ & $-1543987864$ & $-346469352$ & $-50565573653648672$ & $1285083906218241$\\[-1.28pt]
$10$ & $2400793676$ & $4792674447$ & $3306986671$ & $752476026$ & $103426066093392640$ & $-2795539007846161$\\[-1.28pt]
$11$ & $-3726346253$ & $-7412467476$ & $-5081855715$ & $-1102260676$ & $-153405276744657696$ & $4357405112852222$\\[-1.28pt]
$12$ & $4125391132$ & $8170228746$ & $5545315076$ & $1115191981$ & $163335570933331456$ & $-4833001759697703$\\[-1.28pt]
$13$ & $-3164345453$ & $-6232394075$ & $-4168023630$ & $-741229093$ & $-121616485981958528$ & $3723967200384950$\\[-1.28pt]
$14$ & $1585008468$ & $3098757049$ & $2026481296$ & $287635178$ & $60094619803165224$ & $-1894530453316384$\\[-1.28pt]
$15$ & $-461947595$ & $-894118420$ & $-565412849$ & $-48553164$ & $-17697866244112100$ & $572109460409242$\\[-1.28pt]
$16$ & $58940336$ & $112565246$ & $67735905$ & $-154189$ & $2350315394314374$ & $-77653106540484$\\
\hline
$W$, $i$ & $j=6$ & $j=7$ & $j=8$ & $j=9$ & $j=10$ & $j=11$\\ \hline
$5$ & $131572807973$ &  &  &  &  & \\[-1.28pt]
$6$ & $-2818489211016$ & $26778508321$ &  &  &  & \\[-1.28pt]
$7$ & $26843131837541$ & $-452058940215$ & $-5559993019$ &  &  & \\[-1.28pt]
$8$ & $-149632827160561$ & $3406067309038$ & $82444454862$ & $-964513483$ &  & \\[-1.28pt]
$9$ & $542020769747358$ & $-15001564573106$ & $-529439667064$ & $11313419947$ & $-5175810$ & \\[-1.28pt]
$10$ & $-1340068037781961$ & $42663900682696$ & $1938810022414$ & $-57272786816$ & $34351265$ & $2709131$\\[-1.28pt]
$11$ & $2309617620488393$ & $-81785567250363$ & $-4471419281451$ & $163482448284$ & $-88788276$ & $-21194103$\\[-1.28pt]
$12$ & $-2778377671077151$ & $107014305148578$ & $6746563230499$ & $-287887735020$ & $105107515$ & $68270274$\\[-1.28pt]
$13$ & $2289242249524615$ & $-94413225784317$ & $-6669224167198$ & $320414359401$ & $-36482399$ & $-115979246$\\[-1.28pt]
$14$ & $-1232091952546392$ & $53784331076411$ & $4170459704607$ & $-220230189149$ & $-39477435$ & $109718970$\\[-1.28pt]
$15$ & $390356090973608$ & $-17878438582492$ & $-1498681393501$ & $85517519296$ & $42259959$ & $-54849135$\\[-1.28pt]
$16$ & $-55222316805448$ & $2635494207469$ & $236050051640$ & $-14372164602$ & $-11755439$ & $11328065$\\
\hline
\end{tabular*}
\end{table*}

For the left sides use the degree-15 Taylor polynomial of $e^{-t_0ru}$ about zero, a lower bound by the sign of the remainder. For the right sides put $E_0=0$ and approximate $E_d$ on $[0,.4]$ by $P(d)=10^{-9}\sum_{\ell=0}^{11}a_\ell d^\ell$. In ascending order, read across rows, the $a_\ell$ are
{\small\setlength{\arraycolsep}{3pt}
\[
\begin{array}{rrr}
-14240 & 5581510 & -486465975 \\
16692080318 & -268761017365 & 2052927645822 \\
-5880563603669 & -7759001799244 & 100846896835264 \\
-288837817191433 & 377094774797959 & -194165046823194
\end{array}
\]}
At the 251 equally spaced points including both ends we find $|P(d)-E_d|<8\times10^{-5}$. Use $.89566479<\alpha<.89566480$ by the cosine series. For $0\le y\le24$ bound $e^{-y}$ by taking the inverse 64th power of the Taylor sum for $e^{y/64}$ through degree ten, adding between zero and twice the next term before taking the power. For $y>24$ use $0<e^{-y}<10^{-10}$. Direct differentiation gives $|E_d''|<10$, by bounding $y^3|y-2|e^{-y}/\alpha^2$ at $y=\alpha/d$. We check $|P''|<30$ by the polynomial test below. Linear interpolation thus adds at most $40(.4/250)^2/8$, giving $|P-E_d|<10^{-4}$ everywhere. To bound $v$ from above substitute $P-10^{-4}$ for $E_d$ and $.7806247$ for $k$. For $w$ use $P+10^{-4}$ and $.7806248$. The directions follow from $dk<g$, $E_d+2\times10^{-4}<g$ and $.7806247<k<.7806248$.

For each positivity test map the rectangle affinely to the unit square. Use Bernstein degrees two above the polynomial degree in each variable. In one variable the coefficient at index $b$ for $\sum_l c_l z^l$ in degree $m$ is
$\sum_{l\le b} c_l\binom{b}{l}/\binom{m}{l}$.
Apply this formula in each variable. Positive coefficients imply strict positivity by the partition of unity. Start with $u$ in $[-1,0]$ and $[0,1]$. Bisect any undecided rectangle, alternating $r$ and $u$ starting with $r$. The lower and upper bounds for each of $V,W$ take three and two final rectangles respectively. For $30\pm P''$ bisect only in $d$. Subtract the right sides from the left sides in the two speed inequalities and clear $1+d^2$ in the second. All coefficients are positive after subdivision into eight and nine rectangles respectively.

The first step enters a regular test. Using $V<1.008$ from the same coefficients gives $(2a_* S^3/\rho)(4\pi/3)e^{t_0}\,1.008<11$. The last step costs at most $9\cdot10^5$ times the weighted functions by $e^{t_0}<9$ and $V,W>10^{-5}$. Sum the geometric series and omitted centers using a net of directions with projection factor $.999$. The speed in the exponent is $\rho S/t_0\le58.56a_*h_a^4<.994142$. For $\tau=|s|\le U_0$ the tail beyond $\tau+10^{27}$ is at most $10^{28}n^3 e^{\rho\tau-.999t_0(\tau+10^{27}-8H)/S}<e^{-3\cdot10^{13}}$ since $2H/S>.999999$.

\paragraph{Restoring the whole matter algebra.}
To lift this result to arbitrary probes we must restore the small remainder and allow changes of flags. Restore the finite auxiliary coefficients at cost $2n^3 U_0 e^{-10^6}$. At fixed flags expand the remainder of Eq.~\eqref{eq:prop-halo} by Duhamel through twelve insertions. Unitarity bounds the last term by $(6n^3 U_0\,10^{-490})^{12}<10^{-3500}$. Each earlier insertion adds at most $4r_H$ to the radius. Intervening evolutions add their durations plus $10^{27}$ each, with other generations as spectators. Thus an even density localizes at excess $10^{29}$ to relative error $<10^{-3400}$ even with arbitrary centers deleted.

A probe changing flags need not evolve within one pattern. We therefore apply the speed bound to the densities on the boundary instead. Cut auxiliary densities at enlargement $|s|+10^{34}$, keeping full $r_H$ dependence. In the Duhamel commutator propagate the omitted density backwards with cut evolution. Deleting also all densities meeting the probe leaves a term commuting with it and errors involving commutators of densities at the two boundaries. Both densities preserve flags so we can take the supremum over patterns. Separation exceeds $|s|+10^{29}$, giving total error below $10^{-2800}$ including $10^{10}n^6 U_0^2$ for sums and times, also for odd probes.

Thus each Majorana and register unitary localizes at excess $10^{35}$ to error $10^{-2700}$. Evolve exterior tests backwards, using $i\Pi_{\rm F}\Gamma$ for Majorana $\Gamma$ with total parity $\Pi_{\rm F}$ so localized tests commute with all operators on $Z$. Average conjugation by each test and identity equally, and Haar average exterior registers. The commuting averages yield $\mathbb E_Y$ in fewer than $10^{12}n^3$ steps with at most twice the test error each, proving Eq.~\eqref{eq:prop-flat}.

\paragraph{Propagation of one deleted term.}
We can now return to the deleted terms in the cut gauge theory. We want to use the matter speed bound for the coefficient of each product of fields. Even small plaquette fields allow links far from identity, so we first choose a local frame. Transport to the deletion center in coordinate order, within the endpoint radius plus two sites and with boundary signs in the local lift. Use this frame for matter and the block orthogonal rotation $R$ of field indices. Write each term as a sum of rows $C(U)\mathbf W_k$, with matter coefficients $C$ carrying one index for each field. Each row costs at most $\beta^k\sup_U\|C(U)\|$ on the inputs of Eq.~\eqref{eq:prop-four} in its ball, using the norm from a direct sum of matter spaces.

The leading dynamics separates the coefficients from the explicit fields. Evolve $C$ by flat matter dynamics in this frame, with Hamiltonian $H_P$ after rotating back. Multiply on the right in each field index by $R^*e^{s\mathcal M}R$, with skew Maxwell generator $\mathcal M$ giving $\dot e=-d_0^* f$, $\dot f=d_0 e$ for electric and magnetic fields. Here $d_0$ is curl followed by the identity-link isometry. This preserves row norms and leaves bare fields untouched. In midpoint coordinates curl is exterior multiplication by $(2i\sin(k_j/2))_j$, with directional derivative of norm at most one. The fermion contour shift with cubic error $10\mu^3$ gives Maxwell tail below $10^{-10000}$ at excess $10^{35}$.

From initial radius $r'$ at elapsed time $v'$ project to radius $r'+\lfloor v'\rfloor+1.8\times10^{36}$ by matter partial trace and restriction of field indices with incident links. Both contract. Exterior frames cancel and original link arguments remain. For $k\le70$ the projection error relative to the starting row is $\le10^{-1590}$ by Eq.~\eqref{eq:prop-flat} and the Maxwell tail. Each jump costs twice this. Between jumps only crossing terms affect the derivative error, since interior generators commute with projection and exterior ones drop out. Crossing terms miss the smaller interior of excess $10^{36}$ where the unprojected row localizes to the same accuracy. Allow $10^{220}$ for crossing norms by hopping count and bounded incidence, $10^{43}$ for times and jumps. The total relative error is below $10^{-1200}$. The crossing terms extend at most $2J_a+10$ beyond the projection radius.

\paragraph{Corrections to the leading evolution.}
The omitted terms differentiate $C$, insert plaquette fields or change the field equations. In particular the electric energy differentiates the frames themselves. To bound these derivatives use radius below $.42\times10^{42}$ throughout, fewer than $10^{126}$ sites including collar $10J_a$. Let $l_\ell$ bound row frequencies under unit Lie translations of link $\ell$. Such bounds add under products, take maxima under sums and survive partial traces and invariant derivatives for whole representations. We have $\|l\|_2\le10^{281}$. Each site frame contributes $10^{127}\sqrt{10^{42}}$ by path length without repetitions, hence $10^{274}$ for all sites. Allow four sets per stage and $2k$ fixed-representation field frames. Inserted multipliers contribute below $10^{214}$ per link even maximizing over translates since $2(2r_H+1)^3\cdot10^{127}<10^{208}$ bounds all local charges on both legs including those on frame paths. Summing squares over $10^{128}$ links gives norm $\le10^{278}$, allowing 65 stages within the stated bound.

A derivative costs $100l_\ell$ by convolution with the difference of triangular cutoffs flat through $l_\ell$ and linear to zero at $2l_\ell$. Thus the kinetic contribution
$\sum_i(\partial_i C)E_i-ih\sum_i\partial_i^2 C/2$
costs $10^{284}\beta+10^{568}h$ relatively, concatenating the new index by squared summation.

For the matter correction write the short part of $H_{\rm m}-H_P$ meeting the row as $\sum_i B_i F_i$. Commuting a nearest-neighbor step through its coordinate path gives a telescoping sum over at most $3\times10^{42}$ distinct faces, one entry of $F$ between unitary factors per summand. The defining representation occurs in the faithful field with inverse normalization below ten. Squared summation over faces with color factors costs $10^{24}$ in either row orientation. Telescope higher representations on each defining or dual factor through degree $q_b$, with at most $10^{127}$ charges per site. For the localized part of Eq.~\eqref{eq:prop-halo} use $10^{29}$ cells and $10^{10}$ steps per cell. The norm for the new index is thus below $10^{280}$ before averaging. We can work pattern by pattern since rows, derivatives and insertions preserve flags, as does tracing exterior matter by equivariance. Keep full flag dependence through $r_H$. The remainder uses strength $10^{-489}$, $10^{81}$ cells and $10^{27}$ steps. The $10^{12}(2J_a+1)$ axial terms per center use bounded charges and length $J_a$. Thus the commutator costs below $2\cdot10^{282}\beta$, grouping products $B_i C_{\boldsymbol j}$ by $i$ and $C_{\boldsymbol j}B_i$ by $\boldsymbol j$ to multiply row norms.

Finally differentiate $\mathbf W_k$ one factor at a time, moving multipliers left. Without derivatives on coefficients, the link-face coupling differs from $R^*\mathcal M R$ by evaluating the Jacobian on transformed links instead of identity. Four telescoping sums over nearest links insert one magnetic field at cost $10^{34}\beta$ per position including $10^{10}$ for incidence and matrix factors. When derivatives act, use the full coupling before subtraction. The earlier incidence and source bounds apply at $B=\beta$ with other indices unchanged. Long axial terms contribute below $10^{-3000}$ after integration even with prescribed derivatives, each inserting a generator.

\paragraph{Controlling the remainder.}
Every short correction has a small norm on the controlled fields and costs little extra radius. We iterate only these corrections. Let $\mathcal L(v')$ be the projected leading evolution of row $Z$ at time $-v'$. For duration $q'$ use right limits at jumps and write
\[
\begin{aligned}
 \alpha_{-q'}(Z)&=\mathcal L(q')+\int_0^{q'}\alpha_{-(q'-v')}(dR),\\
 dR&=-i[H_a,\mathcal L(v')]\,dv'-d\mathcal L(v').
\end{aligned}
\]
Keep each leading term, stopping after 64 corrections or immediately on jump, projection or long-hop errors. Short corrections contribute below $10^{-53}$ per unit time including all positions, hence below $10^{-11}$ integrated. Each adds at most one field, giving length at most 66. At elapsed time $v$ the radius is at most $J_a+v+65(1.8\times10^{36}+10J_a+20)<v+A_*$. Thus Eq.~\eqref{eq:prop-four} applies to both inputs at every stop, before applying the row. Long hops may extend the multiplier but leave explicit fields inside. Initial rows cost $10^{170}$ per center since $\beta^2/h<10^{162}$ for gauge squares. Retained terms are even differential operators inside $\mathcal W_{i+1}$, commuting with $A_{i+1}$. Together the errors on both inputs over a step are below $2Tn^3\,10^{170}(10^{-704}+130\cdot10^{-1200})+10^{-10000}<b$. By density the estimate extends to $G$ and strong convergence removes the link cutoffs. Reversing both signs proves Eq.~\eqref{eq:prop-step} also for negative time.

\subsection{From one step to the commutator}\label{sec:prop-iterate}

The state after $B$ may fail any subsequent field test. To iterate without projecting this state back onto the band we bound the observable above and below on the full Hilbert space. Only the difference of these bounds needs to be small on the initial band.

\paragraph{A local upper bound.}
Equation~\eqref{eq:prop-step} controls the column of $J$ on $G$ and, by Hermiticity, the corresponding row. To keep just the uncontrolled block of $J$, put $Q=1-G$ and replace $J$ by $J'=A_0+Q(J-A_0)Q$. Then $J-J'=(J-A_0)G+G(J-A_0)Q$ has norm at most $2b$ by Hermiticity and Eq.~\eqref{eq:prop-step}. In the splitting $G\oplus Q$ write
\[
 J'=\begin{pmatrix}D&B_{QG}^\dagger\\ B_{QG}&F\end{pmatrix},
 \qquad c=1+4b .
\]
Only $F$ can act on the exterior $\mathcal W$ since $G$ and $A_0$ are supported inside the cone. $J'\le(1+2b)I<cI$, so the Schur complement of $cI-J'$ gives
\[
 F\le F_{\max}=cI-B_{QG}(cI-D)^{-1}B_{QG}^\dagger .
\]
Replacing $F$ by $F_{\max}$ increases $J'$ to a local operator below $cI$. Adding $2bI$ gives $U\ge J$ with $\|U\|\le1+6b$. Only the $Q$ block changed before addition, so on unit $\psi\in\operatorname{ran}\Pi_*$, $0\le\langle U-J\rangle_\psi \le4b+(2+6b)\|Q\psi\|^2\le5b.$

\paragraph{Accumulating the errors.}
These bounds can be composed because evolution preserves order and commutes with $\Pi_*$. Iterate over $N_{\rm step}=\lceil|s|/T\rceil$ steps, full durations then the residual. Normalize before each step and restore the previous norm bound afterwards. The norm bound grows by a factor $1+6b$ and the expectation gap by at most $5b$ times the previous bound. Iterating on $\pm A$ gives even $U_\pm$ on $X[r_{\rm cone}(s)]$ with
\begin{align*}
 F_\pm&=U_\pm\mp\alpha_s(A)\ge0,\\
 \|U_\pm\|&\le1+\kappa,\qquad
 \|\Pi_*F_\pm\Pi_*\|\le\kappa,\qquad \kappa=200000b .
\end{align*}
Indeed $N_{\rm step}\le 20000$ and $(1+6b)^{N_{\rm step}}\le1+\kappa$.

For separated supports $B$ commutes with $U_+$ and $S=U_++U_-=F_++F_-\ge0$. Hence $B^\dagger S B\le S$ regardless of the energy injected by $B$. Using $F_+^2\le(2+\kappa)S$ gives
\[
 \|F_+ B \Pi_*\|,\ \|F_+\Pi_*\|\le\sqrt{2(2+\kappa)\kappa}.
\]
Since $[\alpha_s(A),B]\Pi_*=-[F_+,B]\Pi_*$ for Hermitian $A$, bounding both Hermitian parts of general $A$ gives $4\sqrt{2(2+\kappa)\kappa}<2\times10^{-50}$, proving Eq.~\eqref{eq:prop-comm}.

\SupplementSection{Simultaneous bounds on the common parameters}{sec:scales}

Slowing the auxiliary fields limits the speed of propagation but lowers the mirror gap. We check that the same parameters put the light levels used in spectroscopy below this gap for both gauge groups.

\subsection{Fixed parameters of the Hamiltonian}\label{sec:scales-a}

To fit the longest straight hop even on the coarsest lattice, we choose its side just above twice the range bound. For the hopping of Sec.~\ref{sec:matter-b} we fix the matching order $R$, range bound $M$ and initial side $N=n_b$ at
\begin{align}
 R&=10^{24},\qquad
 M=10^{21}\left\lceil\frac{51905\times10^{24}}{62204}\right\rceil,
 \nonumber\\
 N&=2M+4\simeq1.669\times10^{45}.
 \label{eq:scales-hop}
\end{align}
Every side on the sequence is a multiple of four and $n>2M$ fixes the lift of each axial hop.

\paragraph{The paired vacuum.}
The test torus must accommodate the density $h_j$ of Sec.~\ref{sec:matter-e}, including the rotation that rearranges the pairs. For its side $m$, angular cutoff $q_b$, support radius $r_H$ and energy rescaling $\delta$ take
\begin{equation}
 \begin{aligned}
 m&=5\times10^{26},&q_b&=10^{124},\\
 r_H&=245\times10^{24},&\delta&=62204\times10^{-48}.
 \end{aligned}
 \label{eq:scales-reg}
\end{equation}
We use $N_c=10^{817}$ for angular quadrature and transport. The support lifts uniquely since $2r_H+2<m$ and $6r_H<M$. With $b_0=.218$ and unscaled $\mathrm L'$ speed $v=.19$, minimizing the dispersion (Sec.~\ref{sec:patch-b}) gives the reference energy in lattice units,
\begin{equation}
 \gamma=aE_{\rm mir}=\frac{2\delta b_0\sqrt v}{1+v}
       \simeq9.93424\times10^{-45}.
 \label{eq:scales-gap}
\end{equation}
The longest axial hop exceeds the inverse mirror scale, $(.999M+1)\gamma\simeq8.28$, but $r_H\gamma<2.44\times10^{-18}$. By Sec.~\ref{sec:matter-b} the total norm of axial hops beyond $r_H$ from one site is at most
\[
 10^{15}\sum_{j>r_H}e^{-\sqrt{j/10^9}}
 \le 2\times10^{24}(1+u)e^{-u},
\]
by integration, with $u=\sqrt{r_H/10^9}>4.9\times10^8$. We retain the full range $M$.

\subsection{Verification along the sequence}\label{sec:scales-sequence}

Ten halvings of $a$ at fixed $L$ test finite refinement at weak coupling. They do not establish a continuum limit at fixed renormalized coupling.

\paragraph{The spectral window.}
To compare the light levels with the mirror threshold we measure energies in units of $1/L$. The reference mirror energy in these units is $n\gamma$. Take
\begin{align}
 n_b&=N,\qquad n=2^j n_b,\quad j=0,\ldots,10,\nonumber\\
 a&=L/n,\qquad x=\frac{25}{13}\,10^{-424}.
 \label{eq:compact-mesh}
\end{align}
Here $45.22<\log_{10}n<48.24$ and $423.71<-\log_{10}x<423.72$. The error $n^{-.30}$ in the ordered energies before subtracting the ground energy [Eq.~\eqref{eq:band-count}] is below $2.72\times10^{-14}$ in box units. Resolving splittings requires Secs.~\ref{sec:spin} and~\ref{sec:sm}.

We chose $M$ as the least multiple of $10^{21}$ with $2M\delta\ge103.81$. Thus $103.81<n_b\delta<103.82$ and $16.5788<n_b\gamma<16.5790$. The window edge $W$ lies between the free three-fermion energy and the exclusion bound,
\[
 3\sqrt3\pi<16.325<W=16.34<16.40<.995n_b\gamma .
\]
From the first halving the window includes the second current line, $2\sqrt{11}\pi<W=21.5<21.6<.995n\gamma$. The margins above $W$ allow for the shifts in Sec.~\ref{sec:band}.

\paragraph{Locating the mirror threshold.}
In $\mathrm{SU}(5)$ the singlet probe of Sec.~\ref{sec:patch-probe} creates a mirror and a light hole. The free hole energy in units of $E_{\rm mir}$ is $\sqrt3\pi/(n\gamma)<.328213\,2^{-j}$. Including the peak half-width $10^{-4}$ puts the upper edge below $1.328313$ initially and $1.006$ from $j=6$ onward.

For any even $n>2M$ and fixed $0<g_0\le10^{-424}$ with $n\gamma\ge10^3$, Eq.~\eqref{eq:band-peak} gives an upper edge at most $1.002+\sqrt3\pi/1000<1.01$. Together with exclusion through $.995$ this locates the threshold within one percent.

\paragraph{Gauge and propagation bounds.}
We check the coefficients controlling propagation. By Eq.~\eqref{eq:compact-tune}, $v_f=1/(1+\xi_f)$ with $\xi_f=(x\rho_f)^2B_f j\log2$. Using $\log2<.7$ gives
$|\xi_f|<.36x^2$, $|v_f-1|<x^2$ and $1/45<e_f/x^2=m_f\rho_f^2v_f<.06$. In particular $x\rho_5=10^{-424}$ and $B_5>0$, so every $\mathrm{SU}(5)$ coupling on the sequence lies in the range of Sec.~\ref{sec:patch-a}. For the speed bound of Sec.~\ref{sec:prop-step} we have $58.56(236001\delta)(1037000010)^4<.994142$ [Eq.~\eqref{eq:prop-halo}], and the gauge charts fit since $8T+20<n_b$ [Eq.~\eqref{eq:prop-scales}].

\onecolumngrid
\subsection{Numerical bounds for the rotations}\label{sec:angular-checks}
We need two locality estimates at identity links. To construct the Hamiltonian we omit distant rotation centers in a single density [Eq.~\eqref{eq:mat-delete}]. To compare two vacuum preparations we must also follow a local operator through several rotations, with less room for it to spread [Eq.~\eqref{eq:ang-radius}]. In both cases we first bound how far one row of the generator reaches, then sum chains of overlapping rows. The evolution parameter measures progress along a path of vacuum preparations. Section~\ref{sec:prop} bounds the physical signal speed separately. We use Secs.~\ref{sec:matter-d} and~\ref{sec:matter-e} and round bounds outwards.

\paragraph{Derivatives of the hopping.}
Momentum derivatives control spatial tails by Eq.~\eqref{eq:mat-chord}. Here $j$ denotes the derivative order. To compute the bounds $h_j,a_j$ of Eq.~\eqref{eq:mat-jets}, divide each derivative by $j!$. Set $q_l=|l|^2$, $p=p_w$, $t=(q_l-.1156)/.6944$ and $z_{\rm w}=S(t)$. On $0\le t\le1$ use $q_l/4-q_l^2/48\le p^2\le q_l/4+q_l^2/24$. We now use $W$ for the momentum-dependent lower bound following Eq.~\eqref{eq:mat-jets}. Set $d=.428^2-.249^2$ and take $W=\min(.249,\rho\sqrt{d/(d+\kappa^2\rho^2)})$. Use $\rho^2\ge p^2(1-p^2)$ at each interval's lower endpoint and $\kappa\le S(t)/(1-p^2)$ at its upper endpoint. Round $W$ down to multiples of $10^{-6}$. Above $|l|=.9$ use $.249$.

At fixed switch, spin and mixing anticommute. Half the derivative norm of the unit Wilson four-vector thus suffices. For formal $\xi$ take the smaller of $5^j/2$ and $[\xi^j]\mathcal P_c$ with $\mathcal P_c=e^\xi[1-c(e^\xi-1)]^{-1/2}/2$, $c=4$ globally and $.81$ in the transition. Indeed the numerator's positive-order derivatives have norm one before division by factorials. Those of $|D_w|^2$ relative to its value along axis 1 cost at most $2(b_2+b_3)/(1+2b_2b_3)$ for $b_i=1-\cos l_i$. For the first bound expand the normalized vector about real momentum, majorizing its change by $e^\xi(2-e^{2\xi})^{-1/2}-1<1$ at $\xi=.2$. At orders one and two also take the minimum with $.5,.75$ respectively by tangent projection and its derivative.

For the switch $S$ of Sec.~\ref{sec:matter-b} let $e_i,d_i^*,f_i$ bound the normalized derivatives of the numerator, denominator and quotient respectively. Use $e_1=d_1^*=.55$, $f_1=2.1$ and, for $i\ge2$,
\[
 e_i=(2i/2.718)^i,\quad d_i^*=\lceil2e_i\rceil,\qquad
 f_i=\left\lceil\frac{e_i+\sum_{k=1}^{i-1}d_k^* f_{i-k}}{0.27}\right\rceil .
\]
On the open disk of radius $t$ about $t>0$, $|E|\le e^{-1/(2t)}$. Maximizing $t^{-i}e^{-1/(2t)}$ gives $e_i$ for $i\ge2$, while $0\le E'\le4/e^2$. The denominator has minimum $2e^{-2}>.27$ at $1/2$. Its first derivative is a difference. In the quotient recursion the two highest derivatives have absolute weights $S,1-S$, giving $f_i$.

Through order 20 we need tighter bounds. Split $[.01,.99]$ into intervals of length $.001$. At each midpoint compute Taylor coefficients $s_i$ of $S$ through degree 31 by division, using $t^2E'=E$. Enclose each $s_i$ throughout the interval by adding and subtracting $\sum_{k=i+1}^{32}|s_k|\binom{k}{i}.0005^{k-i}$ with remainder bound $|s_{32}|=f_{32}$. On the two end intervals of width $.01$ use $3\cdot100^i10^{-20}$ at positive orders by reflection and the same disk, where $|S|\le(e^{1/(2t)-2}-1)^{-1}$ near zero. With $D=2\sqrt{\max q_l}/.6944$ on the interval, bound the axial coefficient of $z_{\rm w}$ by the largest absolute partial sum in increasing $k$ of
\[
 \sum_{k=\lceil j/2\rceil}^j s_k\binom{k}{j-k}
 (1/0.6944)^{j-k}D^{2k-j}.
\]
Indeed the omitted powers of $2l_1/(.6944D)$ have common sign and decreasing modulus, so summation by parts applies. At order zero cap the interval upper bound on $S$ at one and use $.001$ on $[0,.01]$.

Convolve the switch coefficients with bounds for $p^2$, using its upper bound at order zero, the square root thereof at order one by tangent projection, and $\mathcal P_{.81}$ thereafter. Combine this mixing coefficient in quadrature with the kinetic coefficient bounded as above for $c=.81$. Maximize before and after division by $W$, including the global fixed-switch bounds with divisor $.164$ for $a_j$. Round the bounds through order 20 up to thousandths. The first $(h_j,a_j)$ are $(1.040,4.288),(6.200,27.210),(57.336,256.529)$. Use outward intervals of step $10^{-110}$. At midpoints evaluate $E(t)$ by taking the reciprocal of the degree-64 exponential at $1/(512t)$ with remainder bounded by $2/65!$, then squaring nine times.

For $1\le j\le120$ set $Z_j=\lceil[\xi^j]\sum_{i\ge1} f_i[(1.8\xi+\xi^2)/.6944]^i\rceil$. Put $U_1=1/2$, $U_2=3/4$, $U_j=5^j/2$ thereafter, and $V_j=U_j$ except $V_1=.48$. Since $p^2<.2304$ throughout the transition, for $21\le j\le120$ use
\[
 h_j=\left\lceil U_j+0.2304 Z_j+\sum_{k=1}^{j-1}V_k Z_{j-k}\right\rceil,
 \qquad a_j=h_j/0.164 .
\]

\emph{Low momenta on the cone.} The singlet interpolation also uses the low modes completed in Sec.~\ref{sec:matter-d}. For $r_0=.34$, $\nu=2.5$, $y=1-|l|^2/r_0^2$ write
$B^{(k)}(y)/k!=B(y)y^{-2k}P_k(y)$. Then $P_0=1$ and $(k+1)P_{k+1}=y^2 P'_k+(\nu-2ky)P_k$. For $k\le8$ split $[0,1]$ into 300 equal intervals $[a,b]$. Bound $P_k$ by the sum of its absolute Taylor terms about $a$ at radius $b-a$. Multiply by $1.65(t/\nu)^{2k}e^{-t}$ with $t=2k$ clipped to $[\nu/b,\nu/a]$ ($\nu/0=+\infty$). The result $B_k$ bounds the normalized radial derivative. The axial coefficient is bounded by
\[
 r_0^{-j}\sum_{k=\lceil j/2\rceil}^{j}
 B_k\binom{k}{j-k}(2\sqrt{1-a})^{2k-j}.
\]
Maximize over intervals and add $[\xi^j](1.002+e^\xi-1)/[2(1-.116(e^\xi-1))]$ for the kinetic term by the polar estimate, using $r_0^2<.116$. At order one combine $.5$ and the pairing bound $.81$ in quadrature. Through degree eight use the bounds in thousandths
\[
 1040,\ 7222,\ 77844,\ 1171720,\ 22746447,\
 547819640,\ 16060789083,\ 551621600329 .
\]
At higher orders use $5^j/2+1.65(1.732j)^j$. On the axial disk of radius $r_0y/2$ the change in $y$ has modulus at most $y$, so $|B|\le1.65e^{-\nu/(2y)}$. Maximizing the Cauchy bound gives the second term. Round the larger of this low-mode bound and $h_j$ up to thousandths to get $h'_j$.

\paragraph{Restriction of a single density.}
To omit distant rotation centers in Eq.~\eqref{eq:mat-delete} a gap $g=.060$ suffices. Here we can use coarser derivative bounds. Keep $U_1=1/2$ and use $U_j=5^j/2$ from $j=2$ on. For the low pairing $b_{\rm s}$ of Sec.~\ref{sec:matter-e} compose the series with coefficients $3,\lceil1.1\,e_j/2.5^j\rceil$ ($j=1$, $j\ge2$ respectively) with $10\xi+25\xi^2$, rounding up to integers $B_j$. The series $H$ there can be taken as
\[
 [\xi]H=1.76,\qquad [\xi^j]H=\left\lceil U_j+\max\left(B_j,\ .231Z_j+\sum_{i=1}^{j-1}U_i Z_{j-i}\right)\right\rceil,\qquad 2\le j\le24 .
\]
The switch and low pairing vary on disjoint supports. At first order use $.5+.231(2.1)1.8/.6944<1.76$ and $\sqrt{1-y}\, b_{\rm s}'(y)\le .225\sqrt{x}e^{-x}$ with $x=1/y-1$. After removing the resolvent series factors, a projector derivative, a projector change and its derivative cost $M_1=20/g$, $D_0=1/g$, $D_1=40/g+80/g^2$. The commutator, curvature and discarded columns give $2(D_1+D_0M_1)+.2(D_0M_1^2+2D_1M_1)+2M_1$ before multiplication by $2(128K^3)$.

For $p\ge128$ truncate at $p$ and use $u=1/(7.30p)$ without integer rounding. Bound the switch variation by $Z=3f/(.27-2f)$ with $b=2.6u$, $f=.55b+\sum_{j=2}^{10}(2jb/2.718)^j+.264^{11}/.736$. The fixed-switch sum is at most $U=5u/[2(1-5u)]$. Add to $2U+(.231+U)Z$ the bound $.225(10u+25u^2)+1.1\sum_{j=2}^{10}(3.61ju)^j+1.1\cdot.496^{11}/.504$ for $b_{\rm s}$. Bounding $j$ by $p$ in each base gives the geometric remainders. Thus $H(u)<.03$ and $F^6=(1-H/g)^{-6}\le64$. With $r=p^2/2+4$, Stirling's bound and $7.30/(2.718\cdot18.99\cdot.5)<.285$ allow $E(r)=84p\,10^{40}(.285)^p$.

Start with $r_0=110$ and iterate $r\mapsto\lceil1.15r\rceil$ until $r\ge2000$. Append the radii $p^2/2+4$ for
\[
\begin{gathered}
 p=128,256,512,1024,1800,2500,3000,3350,3650,3900,4096,4500,5000,\\
 7000,10000,14000,20000,26000,32768 .
\end{gathered}
\]
These radii and the successive differences in Sec.~\ref{sec:matter-e} give $Z_\lambda<1.143\cdot10^9$.

\paragraph{Rows on the angular paths.}
For the shorter range needed in the vacuum comparison, the gap alone gives a poor estimate. The pairing varies only on $\mathrm R^\prime$, so each insertion selects a particular set of resolvent columns. Return to $H=\mathcal A_{\rm var}$ and $R_u=(H-iu)^{-1}$. Let $\Pi_{\rm R}$ select $\mathrm R'$ and $E_y$ inject its 64 particle and hole coordinates at fine position $y$.
Set $b_u=(.477^2+u^2)^{-1/2}$, $B_u=(.945^2+u^2)^{-1/2}$. Equations~\eqref{eq:mat-project} and \eqref{eq:mat-site-inv} give
\[
 \|\Pi_{\rm R} R_u\|\le b_u,\qquad \|R_u E_y\|_2\le8 B_u,\qquad
 \|R_w R_u E_y\|_2\le8 b_w B_u,
\]
where $\|\cdot\|_2$ is the Hilbert--Schmidt norm. Apply
$(c+t)Y/(1+tY)\le(t+c^2Y)/(c+t)$ to $Y=H^{-2}$ at $(c,t)=(.945^2,u^2),(.477^2,w^2)$. Multiply before taking the site trace for the last estimate, using both $m_2$ and $m_4$ from Sec.~\ref{sec:matter-d}.

Group the generator by closed unit cubes, sharing boundary weights equally. Let $T_0$ bound the cube mean of the edge tangent norm and $Z_0$ the integral of the product of triangle tangent norms, one averaged over the cube and one bounded globally. For the opposite-corner and mean changes of Sec.~\ref{sec:patch-c} and the ordinary transport of Sec.~\ref{sec:matter-d}, which changes all labels, the bounds including sampling error are
\[
\begin{array}{c|rrr}
 & \max T_0 & \int T_0 & Z_0\\ \hline
 \text{opposite corners}&6.382&2.139&24.417\\
 \text{mean}&9.121&2.284&26.280\\
 \text{ordinary transport}&18&4.71&44.2
\end{array}
\]
At each of the $20^3$ positions count the ranks of Sec.~\ref{sec:matter-c} at $t=1/38,3/38,\ldots,37/38$. Divide the four counts by their Euclidean norm, a lower bound on the norm of the corresponding vector sum by nesting. Average the resulting rank-$i$ weights with boundary factors $2^{-k}$ on codimension-$k$ faces, dividing by $19^3$. Denote the full average by $F_i$. For $U_i^{\rm mov}$ give zero weight to sets omitting the changed data. Thus we keep sets containing either opposite corner for the first row, those containing the center for the second and all sets for the third.

A set omitting the changed data has identical endpoint lists, so its edge derivative vanishes. In each corner square of the triangle use $U_i^{\rm mov}$ for the tangent that adds the second of the two endpoint lists. For an unchanged set this addition has no effect. The other tangent can still vary and uses the full weights $F_j$. Integrating the speed $1/[s^2+(1-s)^2]$ in the rescaled coordinate $s$ on the two moving quarters gives bounds $32\max_i U_i^{\rm mov}$ and $(22/7)\sum_i U_i^{\rm mov}$ on $\max T_0$ and $\int T_0$. The area bound is
\[
 3(4.238)\sum_i U_i^{\rm mov}+2(11/7)^2
 \left(\sum_{i\ne j}+\sum_{i>j}\right)\min(U_i^{\rm mov},F_j).
\]
For equal ranks the ordered simplex integral of $2/(a^2+b^2+c^2)$ over spacings $a+b+c=1$ is below $4.238$ counting both orders. Expand in $1-a^2-b^2-c^2$ through order 19 with remainder $6(2/3)^{20}$. For distinct ranks antisymmetry allows the smaller of the two trace bounds. In the corner square where the third vertex dominates take the smaller remaining barycentric weight last, giving $i>j$.

For label $r$ retain the cube enlarged by $r$ coarse steps. Fix the exterior orientations arbitrarily and cut both fermion ends to the enlarged cube. Include all angular registers in this cube in the row support. The Fock lift costs at most one quarter the trace norm of the projected skew matrix, since each particle--hole eigenvalue pair $\pm i\lambda$ contributes $i\lambda(n-1/2)$ at occupation $n$. With $d=64\cdot19^3$, integrating the two local resolvent columns bounds the first matrix term by $dT_0/(8\cdot.945)$. The scalar phase costs $.02338d Z_0$ by Eq.~\eqref{eq:ang-curvature}. These bounds precede the contractive register maps.

\emph{Successive radii.} To bound the change on enlarging a cube, form the series through degree 120 in formal $t$ using Eq.~\eqref{eq:mat-jets},
\[
 V_u=(1-\phi_u\sum_{j>0}a_j t^j)^{-1},\qquad
 P_u=V_u\sum_{j>0}\min(\phi_u a_j,b_u h_j)t^j,\qquad
 W_u=1+P_u .
\]
Here $V_u$ bounds the derivative factors of the resolvent expansion. With one end on $\mathrm R'$, the outermost differentiated insertion and neighboring inverse admit both bounds in the minimum, giving $P_u$ at positive orders. Use $L$ of Eq.~\eqref{eq:mat-chord} at distance $19r+1+k$ to a changed background and $19r+10+k$ to a discarded column, where $k$ counts fine steps to the nearer face along the separating axis. For $r\le18$ take each $L$ in root mean square over positions at fixed rank, weighting as for $U_i^{\rm mov}$ and dividing by $U_i^{\rm mov}$ before the square root (skip zero weights). Then maximize over ranks after frequency integration. For the scalar also allow $F_i$ weights for the reversed trace. For larger $r$ use distance $19r$. The three separating axes cost $\sqrt3$ in norm.

Put $U=V_u^2-V_u+W_u$. With $\overline G_u$ defined below for the projector change, write
\[
 (A,B,C,D,E,F)=
 L\big(P_u,V_u,U,V_u^2 W_u,\overline G_u,W_u^2\big)
\]
componentwise, using the column distance only for $B$. The matrix and scalar increments are bounded by $d$ times the respective integrals with measure $B_u^2\,du/(2\pi)$ of
\[
 1.733(T_0/2)(2b_u A+B+E),\qquad
 1.5Z_0[2b_u AC+b_u^2(4AD+2CF)].
\]
Cut the exterior shell in the larger background, then change the background on the retained ends. The matrix terms change either resolvent, discard an end or change the projector in the commutator. For a local tangent write $\dot P_y$ for the corresponding projector derivative. Differentiating $P^2=P$ gives $[\dot P_y,S]=2\dot P_yS=-2S\dot P_y$ with $S=P-I/2$ of norm $1/2$. Place $S$ opposite the discarded end so only a resolvent reaches that end. For the scalar term the two frequency integrals reduce to one. In the trace with the first tangent localized, the spectral kernel of Sec.~\ref{sec:matter-d} is
\[
 -\frac12\int\frac{du}{2\pi}\frac{1}{(a-iu)^2(b-iu)}
\]
up to the order of the two energies. This follows by differentiating the integral with two simple denominators with respect to $a$. Thus one segment of the trace contains two adjacent inverses. Changing the second tangent in the scalar trace cuts the loop at the tangents into segments of lengths one and two. The three resolvent changes give lengths $(1,3),(2,2),(3,1)$, with $W_u^2$ for two separated inverses and $U$ for two adjacent ones.

For the adjacent inverses in the projector change use $\overline G_u=2\int b_w^2G_{wu}\,dw/(2\pi)$. For each positive order of $G_{wu}$ take the smaller coefficient from
\[
 (V_w-1)(V_u-1)+P_w+\min(1,b_u\phi_w/(b_w\phi_u))(V_u-1),
 \qquad
 \frac{P_u+(B_w/B_u)P_w}{b_w|w-u|}.
\]
The first expression differentiates both inverses or either one alone. For the $u$ inverse alone commute the inverses before the first insertion. At coincidence this gives the positive coefficients of $U$. The second expression follows from the resolvent difference identity.

In each $u$ bin first form $\overline G_u$ by integrating over $w$ coefficient by coefficient. Minimize each of the six $L$ bounds separately at each position in that bin, then average squares over positions as above and integrate over $u$. For $u,w$ respectively use $c=.945,.477$ and 64 equal bins in $0<y\le1$ for frequency magnitude $c(1-y^2)/(2y)$. The measure $B_u^2du/(2\pi)$ or $b_w^2dw/(2\pi)$ has density (both signs) $2/[\pi c(1+y^2)]$. Use the lower $y$ endpoint for the density and the upper for the first expression, since $(V_u-1)/\phi_u$ and $\phi_w/b_w$ decrease with frequency magnitude. For the second expression separate the signs, bounding each factor from above and $|w-u|$ from below by the bin separation. Omit this alternative at zero separation or for unbounded bins.

We can reduce the first scalar increments because only the sum over radii is prescribed. Write the scalar generator as $i$ times a real phase and first freeze this phase at label 14. At earlier labels let $e_r$ be half the scalar difference bound, valid between any two completions, capped at the initial error $.02338dZ_0$ for the zero approximation. For frozen phase $f$ project the preceding approximation onto $[\sup f-e_r,\inf f+e_r]$ over compatible completions. The interval is nonempty. Since the compatible set shrinks, the increment costs at most the decrease in error. At 14 set $e_{14}=0$, recovering $f$ exactly. Thereafter use ordinary differences. This decomposition precedes compression and leaves the phase unchanged. For continuous registers use conditional essential extrema in the projection, giving the same bounds almost everywhere.

\paragraph{The singlet interpolation.}
We also need the spread on the path from site singlets (Sec.~\ref{sec:patch-c}). On the completed fine sector the singlet matrix $A_0$ anticommutes with the endpoint $A$ and $A_0^2=1$. Thus at fraction $s$ of this path the rotation generator is
\[
 K_s=\frac12 A[(1-s)^2+s^2 A^2]^{-1}A_0
 =\frac{R_++R_-}{4s}A_0,\qquad R_\pm=[sA\pm i(1-s)]^{-1},
\]
with the continuous value at zero. The coarse completion stays fixed. Use rows centered at integer sites, with at most $d_c=1760000$ coordinates for both copies. On the varying block the normalized local trace of $A^{-2}$ is below $.61^{-2}$. Its left diagonal block is $\rho^{-2}+\kappa T\Pi_{\rm R} A^{-2}\Pi_{\rm R} T^\dagger\kappa$ in the notation of Sec.~\ref{sec:matter-c}. Above $|l|=.90$ we have $\kappa=1$ and $\rho^2=p^2\ge.18$. Below, the momentum fraction is $<.112^2$. Thus the normalized trace on the left is at most
\[
 1+.139/.18+(.112/.164)^2+(1/.945+.112/.477)^2.
\]
Average with $.945^{-2}$ on the right. The estimate $\langle p_w^2\rangle>.86134$ of Sec.~\ref{sec:matter-e} gives $\langle1-p^2\rangle<.139$. The low left modes have weight below $.019^2$ by the volume bound $.340001^3/(12\pi^2)<.019^2$.

Split $[0,1]$ into twenty equal intervals $[a,b]$. On each let $g_h,g_x$ be the minima of $\sqrt{(1-s)^2+c^2 s^2}$ for $c=.61,.477$ respectively, and $g=\max(.099,\sqrt{(1-b)^2+.01a^2})$. Round down $g_h,g_x$ to multiples of $10^{-12}$ and $g/b$ to multiples of $.001$, using the reduced $g$ throughout. The first row costs
\[
 \frac{d_c}4\min\left((1-b)^{-2},[4a(1-b)]^{-1},
 (g_h^{-1}+.019/g)/(2a)\right).
\]
Use the two formulas for $K_s$, $\|A\|<2$ and the site trace on the left resolvent end. Omit singular entries. For $u=(1-b)/b$ put $V_l=(1-\frac bg\sum_{j>0} h'_jt^j)^{-1}$ for the low modes. The increments cost
\[
 .435 d_c\left[
 \frac{L(P_u)}{g_h g_x}
 +L\left(\frac{\chi V_u}{2b g_h}+\frac{.019V_l}{2b g}\right)\right],
\]
where $P_u$ uses $b/g_x$ in place of $b_u$. The first term changes the exterior by the resolvent identity, exposing two right ends. The second discards columns, with $\chi=1.031$ on the last two intervals and one elsewhere. Indeed after stripping one factor $s$ from a positive order, $.249/\sqrt{(1-s)^2+.249^2s^2}$ increases up to $s=1/(1+.249^2)$ and never exceeds $1.031$. For each $L$ choose the order at chord $(1899/1900)(19r-9)$ rounded down to hundredths. Multiply at this order by the root mean square of $[(19r-9)/(19r-9+m+k)]^j$ for the 19 offsets $-9\le i\le9$, $k=9-|i|$, with $m=1,10$ respectively.

\paragraph{Propagation through the rotations.}
In summing chains of rows we fix any conserved flags. The compressed orientation registers evolve and count in every row that reads them. To reduce the largest row bounds without changing the ordered evolution, replace the original angular path parameter $s$ by a coordinate $\tau$ that advances more rapidly where the angular tangent is large. Divide the row bounds by $d\tau/ds$ given by
$\omega+(1-\omega)T_0/\overline T_0$,
with $\omega=.48,.46,.44$ in table order and $\overline T_0$ the tabulated integral bound. Test the entire vector of row bounds at $T_0=0$ and $\max T_0$. A common convex combination bounds intermediate values since the denominator is affine and shared. The new duration is at most one since $\int T_0\,ds\le\overline T_0$.

Let $J_c$ bound the first restriction at label $c=2$ and each later increment from the preceding label to $c$. For consecutive angular labels $r<c$, denote the matrix and scalar difference bounds at the inner radius $r$ by $M(r),S(r)$. These are the two integrals following the definition of $A,\ldots,F$, including the factor $d$. With the new time variable we use
\[
 \begin{aligned}
 J_2\,d\tau/ds &= dT_0/(8\cdot.945)+.02338dZ_0-e_2,\\
 J_c\,d\tau/ds &= M(r)+
 \begin{cases}
 e_r-e_c,&c\le14,\\
 S(r),&c>14,
 \end{cases}
 \end{aligned}
\]
with $e_r=\min\{.02338d Z_0,S(r)/2\}$ for $r<14$ and $e_{14}=0$. Below, $s$ measures elapsed $\tau$ on angular paths and the original interpolation fraction on the singlet path.

For the angular paths take $2,3,4,5,6,7,9,11,14,17,20,25,30,35$, steps of seven to 175, then $180,187,195,210,225$. For the singlet take the same labels through 35, steps of eight to 67 and of 15 to 172, then $180,195,210,225$. Both lists end with
$240,275,310,360,420,500,600,750,950,1200,1700,2300,3500$.
Begin with short rows through labels 91 and 180 respectively. In the commutator integral for a local operator, terms disjoint from its support act by an isometry. Iterate on overlapping rows, removing from subsequent evolution all rows touching the previous support. Thus consecutive rows touch and rows two steps apart are disjoint. With $\sigma=1$ for enlarged cubes and $0$ for the singlet, labels $a,b,c$ and successive center displacements $i,j$ obey
\[
 |i|_\infty\le a+b+\sigma,\quad |j|_\infty\le b+c+\sigma,\quad |i+j|_\infty>a+c+\sigma .
\]
The same inequalities hold for shortest periodic lifts. For each signed axis, taken as axis 1, weight a step by $2J_c e^{\lambda j_1}$. A bound $y^k$, $y=\lambda v$, on the weighted sum over $k$ rows at fixed first center gives $e^{\lambda v s}$ at time $s$ by time ordering.

For angular changes use $\lambda=.096$. Assign weights $1/500\le w_{ab}(i)\le w_b$ with $w_b\ge1$, using equality on the right unless $a,b\le9$. For both values of $T_0$ verify
\[
 \sum_{c,j}2J_c e^{\lambda j_1}w_{bc}(j)\le y w_{ab}(i),
 \qquad 500\sum_b2J_b w_b\le y
\]
and the first inequality with $y w_b$ on the right when the last displacement constraint is omitted. For the singlet use $\lambda=.08$ and pairs of steps, retaining that constraint within each pair. For fixed $a$ impose the two overlap conditions and the exclusion in the preceding display for $i,j$, now with $\sigma=0$. Let $S_a$ be the sum of $4J_bJ_c e^{\lambda(i_1+j_1)}w_c$ over $b,c,i,j$. Verify $S_a\le y^2 w_a$ with $w_a\ge1$. The first row costs $\sum_a 2J_a w_a<.01y$ and a remaining single step less than $10y w_a$. Backward summation thus gives $y^k$.

To generate weights start at one. Replace each component by its weighted sum, maximizing over the two angular endpoints where applicable. Divide all components by the new unrestricted $w_2$ and impose the lower bounds. After 13 angular or 18 singlet iterations verify the inequalities directly. Use cumulative sums along each axis to subtract forbidden box intersections. For the angular iteration round $2J_c$, the exponential weights and the normalized row weights upward to multiples of $10^{-36}$. For the singlet round $J_c$ upward on a $10^{-120}$ grid and the exponentials and normalized weights upward on a $10^{-54}$ grid. After clearing denominators, use integer arithmetic for both the full sums and the forbidden terms. For the long rows retain the small coefficients as ratios of integers through the minimization over orders. The angular bounds hold at $v=(20.261,21.422,41.323)10^9$. On each singlet interval take $v=\lceil\lambda^{-1}\sqrt{\max_a(S_a/w_a)}\rceil$.

\emph{Longer rows.} We sum the weaker rows through label 3500 by perturbation. For angular and singlet paths respectively use
\[
 (l,R,b,\mu,q)=(113,92,858,.0041,.012),\quad(1200,180,2161,.003,.08).
\]
Here $l$ is the initial block radius, $R$ the short radius bound, $b$ a buffer, $\mu$ the new decay rate and $q$ the fractional speed increase. Summing over initial centers and six axes bounds the short evolution's error of deletion outside radius $r$ by
$12(2l+2R+1)^3e^{-\lambda(r-l-2R-vs)}$
at time $s$. Take successive differences of restrictions starting at radius $\lceil vs\rceil+b-1$. Shell $j\ge1$ costs at most $\epsilon_* e^{-\lambda(j-1)}$ with $\epsilon_*=24(2l+2R+1)^3 e^{-\lambda(b-l-2R-1)}$.

Let $\alpha_t$ evolve a unit block operator $A$ over any subinterval of length $t$ with all rows through label 3500. For even target contractions $B$ let $d$ be the periodic distance along the chosen axis from the initial block center to the target support. Take the supremum over $A,B$ and all subintervals,
\[
 M_*=\sup \tfrac12\|[\alpha_t(A),B]\|\, e^{\mu(d-(1+q)vt)} .
\]
For larger inputs use twice the sum of block bounds by averaging the pulled-back target over unitary bases on disjoint blocks.

Evolve with short rows to time $s\le t$, then with all rows through label 3500. Differentiating in $s$ inserts commutators with weak rows. For rows touching the first ball, Jacobi's identity leaves only the commutator of the evolved weak row with the target after discarding an isometric rotation. Farther rows commute with the first ball, so only shells $j\ge1$ contribute. Put $u=vs$. For a block displaced by $x$ from the initial center the remaining evolution lasts $t-s$ and the target distance is at least $d-|x_1|$. After multiplication by the initial weight the block bound is therefore $M_*e^{\mu(|x_1|-(1+q)u)}$.

For weak rows of enclosing radius $h=c+\sigma$ write $\widehat J_h$ for the larger endpoint bound on $J_c$ or the singlet interval bound. Set $N_h=\lceil(2h+1)/(2l+1)\rceil^3$, $d_h=h\mathbf{1}_{h>l}$, $V(l)=(2l+1)^3$ and
$I_k(a)=\int_0^\infty[2(a+u)+1]^k e^{-q\mu u}du$.
Each row touching the first ball fits in $N_h$ blocks with centers within $d_h$ of the row center. The row centers lie within $r=u+b+h$ of the initial center. Summing their axial weights gives at most $2(2r+1)^2 e^{\mu r}/(1-e^{-\mu})$. The commutator and the block bound each supply a further factor of two, giving $K_1$ below.

For shell $j\ge1$ put $r=u+b+j$. A row meeting the shell has center within $r+h$, giving at most $[2(r+h)+1]^3$ choices. The commutator is supported in the union of the shell's enclosing cube and the row cube. Covering them separately takes at most $2[2(r+h+l)+1]^3/V(l)$ blocks in total, with centers within $r+2h$ of the initial center. Assign any overlap to just one block. Thus for fixed $h,j$ the contribution is bounded by
\[
 \frac{8\widehat J_h M_*}{V(l)}\,\epsilon_* e^{-\lambda(j-1)}
 [2(r+h+l)+1]^6 e^{\mu(r+2h-(1+q)u)}\,\frac{du}{v}.
\]
Bound the growth of the sixth power in $j$ by $e^{6j/b}$ and sum the geometric series. Extending the $u$ integrals to infinity gives the following two coefficients of $M_*$ on angular paths,
\begin{align*}
 K_1&=\sum_h \frac{8\widehat J_h N_h e^{\mu(b+h+d_h)}I_2(b+h)}{v(1-e^{-\mu})},\\
 K_2&=\sum_h\frac{8\epsilon_* e^\lambda \widehat J_h e^{\mu(b+2h)}I_6(b+h+l)}
 {vV(l)(e^{\lambda-\mu-6/b}-1)}.
\end{align*}
Integration by parts gives $q\mu I_k(a)=(2a+1)^k+2kI_{k-1}(a)$ for $k\ge1$, with $I_0=1/(q\mu)$. As a check, let $R_{\max}$ be the largest ratio of the weighted row sum to its bound $y w_{ab}(i)$ or $y w_b$, over both angular endpoints. Upper bounds for the short rows and the two long-row contributions are
\[
\begin{array}{l|ccc}
 &R_{\max}&K_1&K_2\\ \hline
 \text{opposite corners}&.999986&.631766&.024224\\
 \text{mean}&.999982&.663047&.025424\\
 \text{ordinary transport}&.999982&.687883&.026376
\end{array}
\]
Thus $K_1+K_2<.656,.689,.715$ respectively.

On the singlet path use the shell count also for the first ball, setting $K_1=0$. The operator restricted to that ball has norm at most one, giving 8 at $j=0$. The sum over $j\ge1$ adds $8\epsilon_* e^\lambda/(e^{\lambda-\mu-6/b}-1)<1$ since $\epsilon_*=24(2761)^3 e^{-48}<10^{-6}$ and $\lambda-\mu-6/b>.06$. Using 9 for the combined factor gives $K_2<.31$ on every interval.

The short evolution alone contributes at most $e^{\mu b}(1+\epsilon_* e^\lambda/(e^{\lambda-\mu}-1))<2e^{\mu b}$ by the same shell decomposition. Hence
\[
 M_*\le 2e^{\mu b}+(K_1+K_2)M_*,
 \qquad M_*\le \frac{2e^{\mu b}}{1-K_1-K_2},
\]
which is below 680 and 4000 for the angular and singlet paths respectively.

For a duration bounded by $\Delta$ take the next strictly larger integer distance $\lfloor(1+q)v\Delta\rfloor+1$. With $\Delta=1$ this gives $20504132001$, $21679064001$ and $41818876001$ for the three angular paths. For the twenty singlet intervals with $\Delta=1/20$ the distances sum to at most $23739956520$, giving the fourth contribution in Sec.~\ref{sec:matter-d}.

\emph{Uniform rotations.} The remaining homogeneous factors admit a direct Fourier estimate. Sum positive normalized axial derivatives in coarse momentum through order 3600 with weights $w^j$, $w=1/864000$. A switch with argument variation $d\le309w$ costs $6d$ since $\sum_{j=1}^{3600}(2jd/2.718)^j\le.75d$ and the denominator exceeds $.27$. In units of $w$ allow $500/19+11<38$ for fine terms including cell phases, $.218[6(2.61)(1+w)+1]<4.1$ for the bond, $3+.26$ for coarse hopping and $6(309)/512<4$ for the join. Even doubling gives $<100$.

At gap $g$ let $d_0,d_+$ bound the zeroth and positive orders of the path derivative. Resolvent expansion for the Kato commutator bounds the positive generator sum by $[(d_0+d_+)(1-100w/g)^{-3}-d_0]/(2g)$. Use $(4,0),(1,0),(32,100w)$ at gaps $.00195,.00195,1$ in the deformation of Sec.~\ref{sec:matter-c}, and the last pair with $g\ge.00195$, $\int ds/g<11$ on each reference cone. The integral of the bound is $<331$. Zeroth order evolves unitarily, giving $3600!\,e^{331}(rw)^{-3600}$ per Fourier coefficient at maximum-norm radius $r$. Summing cubic shells beyond $8\cdot10^9$ gives $<10^{-2800}$. For $\sqrt{\mathcal A_+}$ use a contour at distance $.000975$ from the spectrum, bounding the resolvent sum by $(.000975-100w)^{-1}$.

\paragraph{Polynomial used in the curvature estimate.}
The size of the local phase enters the first row bound for every angular path. To exploit the cancellation of low powers of the Hamiltonian in Eq.~\eqref{eq:ang-curvature}, approximate $1/[2(x+y)^2]$ in the energy magnitudes $x,y$ before antisymmetrization. For $i>j\ge0$, $i+j$ odd and at most 17, use $T_i(x/2)T_j(y/2)$ for odd $i$ and $-T_j(x/2)T_i(y/2)$ otherwise, with $T_i$ the Chebyshev polynomial of the first kind. The coefficients of $p_{17}$ are $10^{-12}w_{ij}$ from row $w$ in increasing order of $i$, then $j$.

For $i+j=17$ the sum of the bounds on the 17 cyclic words of Sec.~\ref{sec:matter-d} is $.02770625$ for $9\le i\le14$, $.0267859375$ for $i=15,16$ and $.02845703125$ for $i=17$. To count them move the consecutive kinetic pair around the cycle. When a tangent splits the pair the word costs $.31^2/2^7$. Otherwise use $.31^2/2^6$, replacing one $.31$ by $1/2$ if the pair meets the local end (possibly through a pairing). To check $.31$, use $4s_{\rm w}^2=1-(1-\sum_i b_i)^2/|D_w|^2$ with $b_i=1-\cos l_i$. Bound $1/|D_w|^2$ below by the first 48 terms of its geometric series about $|D_w|^2=25$. The moments $\langle b_i^k\rangle=2^{-k}\binom{2k}{k}$ give $\langle s_{\rm w}^2\rangle<.092$. Multiply the word sums by $|w_{ij}|10^{-12}/4$, doubling at $j=0$ for the constant Chebyshev factor. This gives at most $.00201516480$.

To bound the residual use rows $U_k,V_k$ times $10^{-14}$ as coefficients of $T_j((x-.937)/.773)$ in order $j=0,\ldots,39$, with full constant term. Integer arithmetic gives
\[
 \begin{gathered}
 \left\|\tfrac12-(x+y)^2\left[p_{17}(x,y)+\sum_{k=1}^{16}U_k(x)V_k(y)\right]\right\|_1<6.171\cdot10^{-9},\\
 \tfrac12\sum_{k=1}^{16}\left[U_k(x)^2+V_k(x)^2\right]\le.00565(.25+x^{-4}).
 \end{gathered}
\]
For the first norm substitute $x=.937+.773(z+z^{-1})/2$ and similarly for $y$ with another variable, then sum absolute Laurent coefficients. For the second inequality multiply the right side minus the left by $x^4$ and bisect $[.164,1.71]$. Stop on each interval when the constant Taylor term about the midpoint exceeds the sum of absolute higher terms weighted by the corresponding powers of the half-width.

\begingroup
\fontsize{8}{9}\selectfont\ttfamily\raggedright\interlinepenalty=10000
\setlength{\parskip}{1.6pt}
\noindent\hangindent=3em\hangafter=1 \makebox[3em][l]{w}\ignorespaces 3919487485939 -4405336021938 3317740310525 4081795711441 -2325358878888 -1964431792684 2705328547918 2823487077696 1433700120191 -1029104842921 -956641541605 -555743924339 1722336975743 1910382036577 755110548521 315931381066 -436600912525 -362748044430 -229074570812 -78470286236 1116817687623 953624334472 407028898405 101946361619 32273425183 -142011752333 -144496412843 -56514551833 -24754411169 532430103607 496168248562 126173164365 40147267692 -44409216147 -34888569266 -17727655654 271979608522 149239540832 48228457748 -7073292515 -10574230024 78931358962 56084219898 -1456714910 29986345321\par
\noindent\hangindent=3em\hangafter=1 \makebox[3em][l]{U1}\ignorespaces 40859594525770 -75597531276507 61932325879505 -44435563214347 26974136265999 -12573689172167 3143802382470 1004381538161 -1219065430179 46717822547 528440459164 -63647465330 -135937541031 -58208914073 -9543865373 -1567974050 104116695 -68576982 26391666 -10381092 4077041 -1598864 626153 -244900 95669 -37331 14551 -5666 2204 -857 333 -129 50 -19 8 -3 1 0 0 0\par
\noindent\hangindent=3em\hangafter=1 \makebox[3em][l]{V1}\ignorespaces 34572850981076 -55466038018166 36913361389445 -21390539401373 10916105798604 -4903855761381 1945684237473 -712910456618 278023262361 -132775125250 62965995537 -19936319229 8933682491 -3661417580 1428628091 -575437159 228600856 -90680638 35873002 -14157756 5575687 -2191642 859977 -336914 131804 -51495 20095 -7833 3050 -1187 461 -179 69 -27 10 -4 2 -1 0 0\par
\noindent\hangindent=3em\hangafter=1 \makebox[3em][l]{U2}\ignorespaces -710398460852 -2666364727238 9600567474867 -14717157357929 14661018907502 -9414059667035 2253193637214 2619203342342 -2994010428188 708865172903 823640082237 -105283331418 -290335243866 -100539393695 -21727325909 -1384413582 -417262002 114745790 -46757961 18515636 -7311964 2880658 -1132494 444396 -174094 68100 -26603 10380 -4046 1575 -613 238 -93 36 -14 5 -2 1 0 0\par
\noindent\hangindent=3em\hangafter=1 \makebox[3em][l]{V2}\ignorespaces -11166357478515 26522918556054 -27154370400191 21361716695509 -12764330121476 5545599639752 -1482973513700 46583102809 102580490132 27312685907 -43510084833 -7926575828 -289019165 220772552 108065865 -35382449 19798636 -9262322 4136747 -1788372 755953 -314397 129179 -52586 21252 -8539 3415 -1361 540 -214 85 -33 13 -5 2 -1 0 0 0 0\par
\noindent\hangindent=3em\hangafter=1 \makebox[3em][l]{U3}\ignorespaces 1941068728574 -2069842456858 434133705159 -1144814377600 4160383694874 -6420843160454 5060486116764 -591583497454 -2488213180993 1519965505185 991203534317 -404741019525 -441310231702 -153375208269 -27545968017 -3111280170 -94593700 -34910058 12735533 -5206029 2110547 -849969 340470 -135780 53953 -21372 8445 -3329 1311 -514 203 -78 32 -11 5 -1 1 0 1 0\par
\noindent\hangindent=3em\hangafter=1 \makebox[3em][l]{V3}\ignorespaces 2860493059686 -3884952130600 6583505316978 -10798101090389 10290911529164 -5794509947343 1514826786018 303104280880 -352146150812 9246741381 64321530367 19519215282 -871238469 -21102661 -277331021 74143948 -32138050 12694073 -4993601 1951547 -758759 293781 -113358 43615 -16738 6411 -2449 936 -355 137 -50 21 -6 4 0 2 1 1 1 1\par
\noindent\hangindent=3em\hangafter=1 \makebox[3em][l]{U4}\ignorespaces 208611882697 -1551559272895 2671972828797 -2214613596502 873101767691 -466256673035 1712338142195 -1863233416293 -394605652216 2276380424088 381664418702 -894663534300 -626895106197 -191227474020 -34233180041 -3274414973 -281740021 29223490 -13725315 5511650 -2204506 878687 -349174 138390 -54722 21594 -8506 3345 -1314 514 -203 78 -32 11 -6 0 -2 -1 -2 -1\par
\noindent\hangindent=3em\hangafter=1 \makebox[3em][l]{V4}\ignorespaces -1584491794806 5183001244670 -3224816799078 3346579589506 -6017040931590 4971972000871 -1664223194045 -351033910822 446643475061 -11716102369 -69884024568 -22846639944 748024107 -63005601 304726055 -84071025 36305993 -14488821 5784090 -2302294 914192 -362268 143296 -56595 22316 -8791 3456 -1360 533 -210 82 -32 13 -4 3 0 1 1 1 1\par
\noindent\hangindent=3em\hangafter=1 \makebox[3em][l]{U5}\ignorespaces 555054858244 -248317468119 23203228433 -671847216677 1957054018831 -1515015297097 179564786052 323900682879 1130460913298 840356948174 -765240743612 -1120909218569 -566339086028 -157628953354 -26193657815 -2717342301 -124763207 -14373037 4502868 -1868136 768187 -313613 127275 -51400 20671 -8285 3310 -1320 524 -208 82 -33 13 -5 2 -1 1 0 0 0\par
\noindent\hangindent=3em\hangafter=1 \makebox[3em][l]{V5}\ignorespaces 1223181058870 -1135401840669 3595207857987 -2080798390651 2679292817679 -4101822587044 1754191597641 256256562265 -454386658452 25042315790 78066217879 21585463276 -637803967 -305794637 -209340766 36047662 -16449528 6191992 -2351519 892017 -338070 128025 -48443 18315 -6918 2611 -984 370 -140 52 -20 7 -4 0 -1 -1 -1 -1 -1 -1\par
\noindent\hangindent=3em\hangafter=1 \makebox[3em][l]{U6}\ignorespaces 5870378259 -421387926833 1076904473774 -173700600676 -254990206452 -3680498718 1381866232269 431451982414 -500775379727 -590571959425 -890544289945 -702539652846 -311569549663 -81068871294 -13595360363 -1230040563 -117797585 15766398 -7169216 2907367 -1173626 471878 -189072 75529 -30092 11962 -4745 1879 -742 294 -115 46 -17 7 -2 2 0 1 1 1\par
\noindent\hangindent=3em\hangafter=1 \makebox[3em][l]{V6}\ignorespaces -860422329472 2437239964907 -1487229143680 3325538264397 -1564369519901 3032961970757 -2326604076526 -231335370046 533851584564 -58423705447 -104423042487 -29855469723 -57970088 148160099 260540387 -56562228 25252950 -9886860 3893994 -1532187 602331 -236581 92840 -36403 14259 -5582 2182 -854 332 -130 50 -20 8 -3 2 0 1 1 1 1\par
\noindent\hangindent=3em\hangafter=1 \makebox[3em][l]{U7}\ignorespaces 331497424450 237562923069 -217127189191 -332952200720 1388253662316 264473003777 -177861765173 -976620399892 -681280336107 -323275504095 -332879624697 -285129776816 -128513906679 -35239765665 -5572533934 -656313277 455077 -14594229 5722254 -2354493 962772 -391618 158580 -63967 25717 -10309 4122 -1644 655 -260 103 -41 17 -6 3 0 1 1 1 1\par
\noindent\hangindent=3em\hangafter=1 \makebox[3em][l]{V7}\ignorespaces 922391725495 -1758869677227 2278516793109 -2095644179386 2979848221669 -1644162597493 2891330577419 -307589045996 -950856744296 9270177913 124368916814 34302098370 -476202320 -539985017 -283236745 41208417 -19933940 7539271 -2891760 1109965 -426279 163771 -62927 24180 -9288 3569 -1369 527 -201 78 -29 12 -4 2 0 1 0 0 0 0\par
\noindent\hangindent=3em\hangafter=1 \makebox[3em][l]{U8}\ignorespaces -83696775949 -146612303860 668667815957 602095265951 -418959332824 -852437449172 -669705983763 -367840727058 -271100307493 -86293233193 -129387010788 -109517504382 -53760317035 -13817502335 -2591117603 -149124110 -51486396 15496768 -6543461 2688869 -1098987 447088 -181150 73138 -29438 11816 -4731 1890 -754 300 -119 47 -18 8 -2 2 0 1 1 1\par
\noindent\hangindent=3em\hangafter=1 \makebox[3em][l]{V8}\ignorespaces -837614057916 1669262940831 -1878984050192 2103753203319 -2148340265893 2319153555980 -1269436286134 1563302586702 1146655105087 -253944928888 -269058288240 -71497513211 -4205654407 172509989 305590415 -51470171 24376687 -9368757 3644597 -1418578 552300 -215035 83711 -32576 12673 -4927 1915 -743 289 -111 44 -16 7 -2 2 0 1 1 0 0\par
\noindent\hangindent=3em\hangafter=1 \makebox[3em][l]{U9}\ignorespaces 203102704797 303756883843 -277320779797 -985262375724 -391873895547 -347875241428 -9156478563 -152492970173 -43306172608 -80523050804 -57455114392 -41490187215 -13333556978 -4113792090 -309425240 -159338486 41462622 -18734558 7767424 -3211604 1320319 -540108 219991 -89264 36099 -14555 5853 -2348 940 -375 150 -60 24 -9 4 -2 1 0 0 0\par
\noindent\hangindent=3em\hangafter=1 \makebox[3em][l]{V9}\ignorespaces 658696004104 -1564319723610 1572819229487 -1889631543805 1934519565662 -1914887343534 1471046310133 -712607152542 83383186327 1157498740568 559031466107 110037791294 166272335 -1923460152 -632640377 54978077 -32734947 12330909 -4758816 1838744 -711008 275050 -106415 41170 -15922 6157 -2378 920 -354 137 -52 21 -7 3 -1 0 0 0 0 0\par
\noindent\hangindent=3em\hangafter=1 \makebox[3em][l]{U10}\ignorespaces -319520807754 73526512122 -667560373541 453602170845 -475221779359 390281725596 -351903007874 222714778767 -140298008788 50260004792 -21349968356 -2537078351 -13577103797 -910257226 -1359659291 305816740 -153903430 62731009 -25951979 10655663 -4351243 1768447 -715788 288678 -116057 46526 -18607 7423 -2958 1173 -469 182 -76 26 -14 2 -5 -2 -3 -2\par
\noindent\hangindent=3em\hangafter=1 \makebox[3em][l]{V10}\ignorespaces -35068260896 60841224369 -212805484785 302366582959 -486015527837 468274669300 -390161472477 21794805599 311728868460 -544467556263 269067118191 326120803786 139169617710 25806147009 3738118650 -28419368 86637733 -30200624 11170991 -4130249 1525409 -562430 206908 -75910 27756 -10111 3665 -1323 474 -170 59 -22 7 -3 1 0 0 0 0 1\par
\noindent\hangindent=3em\hangafter=1 \makebox[3em][l]{U11}\ignorespaces 2125757447119 -4303506073045 4381173087590 -4424471270449 4285802127201 -3874420407900 3145194409625 -2203449526601 1245877630423 -529163010398 168772753153 -102576702742 84260009132 -14260794307 13397573482 -4799563143 2211117458 -952170516 408856994 -174076320 73581519 -30903378 12904719 -5361081 2216862 -912852 374460 -153074 62376 -25344 10270 -4152 1674 -674 270 -109 43 -18 6 -4\par
\noindent\hangindent=3em\hangafter=1 \makebox[3em][l]{V11}\ignorespaces 2343381397253 -4717789139052 4772782957873 -4766786867802 4578062071245 -4122031275899 3375163085471 -2436262267588 1483338934946 -724985862011 272016217394 -118151990702 80697295499 -26084814771 13534963224 -5720795857 2490482031 -1068411908 454644536 -192046558 80595700 -33627973 13958528 -5767099 2372750 -972511 397225 -161735 65664 -26588 10741 -4328 1742 -698 281 -111 45 -17 7 -2\par
\noindent\hangindent=3em\hangafter=1 \makebox[3em][l]{U12}\ignorespaces 392408406758 -769678444416 727411626845 -662071776854 586751418690 -513554651826 457162763692 -415848870903 375698584163 -310023220422 214247819296 -112307669962 53224854834 -34281179426 15343443684 -7841989856 3720441162 -1745445047 803860307 -364673365 163270515 -72260353 31657448 -13744834 5919986 -2531567 1075626 -454384 190943 -79857 33254 -13795 5706 -2348 965 -390 166 -60 32 -5\par
\noindent\hangindent=3em\hangafter=1 \makebox[3em][l]{V12}\ignorespaces 455559500452 -891786341787 837999582337 -757801673442 668658112079 -587017241599 527798577435 -486629978412 444370389283 -372709526779 267596414963 -154265722945 76354800198 -43302731593 21066822034 -10339027210 4910307475 -2286117042 1045735816 -471190105 209560682 -92149381 40119048 -17313809 7413966 -3152744 1332381 -559929 234135 -97444 40393 -16678 6862 -2819 1148 -478 184 -86 23 -29\par
\noindent\hangindent=3em\hangafter=1 \makebox[3em][l]{U13}\ignorespaces -130234353180 255800560618 -242721100632 224458017603 -204338520114 185497286599 -168187339683 151345255318 -132799261436 112697068464 -91722768006 70818081283 -48289422066 28582724731 -17152912234 9506690369 -5117115840 2663369283 -1349224026 667720878 -323837768 154310063 -72398383 33503845 -15317229 6926054 -3101884 1376417 -606359 264836 -115177 49611 -21306 9163 -3771 1804 -505 555 152 349\par
\noindent\hangindent=3em\hangafter=1 \makebox[3em][l]{V13}\ignorespaces -139951465592 275138918780 -261854892183 243250871758 -222606974967 202660020872 -183490432498 164113453528 -143183762433 121475174932 -99763983434 78045217208 -54724107633 33454612864 -19852698434 11084502156 -5952274213 3089715612 -1559119825 768098862 -370688676 175733111 -82022232 37762483 -17176044 7728626 -3444227 1521644 -666995 290314 -125581 53952 -23124 9774 -4196 1702 -779 253 -168 -15\par
\noindent\hangindent=3em\hangafter=1 \makebox[3em][l]{U14}\ignorespaces 33801039074 -67068183428 65549089742 -63017842879 59538599597 -54964482408 49502519867 -43487864895 37639467900 -32211043660 27202989902 -22285167847 18028608294 -13927187652 9467139496 -6141385441 3745899726 -2180708091 1219613445 -659218767 346015021 -177060129 88613197 -43492301 20980259 -9967552 4670161 -2162271 989533 -448666 201479 -89650 39890 -17045 7936 -2825 2024 111 843 433\par
\noindent\hangindent=3em\hangafter=1 \makebox[3em][l]{V14}\ignorespaces 34783338951 -69145566755 67893614302 -65641345946 62275193096 -57590934647 51849419590 -45551113836 39470579896 -33831743849 28582628548 -23574123549 19351517052 -15325028157 10785628995 -7106633791 4395252577 -2582301447 1453287369 -788748817 415047128 -212672727 106489312 -52259257 25194032 -11958386 5595909 -2587372 1182090 -535376 239737 -106768 47060 -20561 9256 -3708 2155 -409 924 357\par
\noindent\hangindent=3em\hangafter=1 \makebox[3em][l]{U15}\ignorespaces -9944103915 19844677940 -19656755168 19222245870 -18418115654 17236314021 -15745283000 14106894053 -12421402516 10779077182 -9232776614 7890695194 -6652025831 5497266937 -4433780249 3310439496 -2323061923 1536930954 -965981533 580725739 -335899411 187904825 -102067232 54050847 -27967162 14196378 -7065057 3471973 -1670672 801614 -374008 176397 -80341 36184 -19026 6366 -6276 -1882 -5040 -6222\par
\noindent\hangindent=3em\hangafter=1 \makebox[3em][l]{V15}\ignorespaces -10836166110 21620481005 -21407011426 20922665431 -20047063837 18774694784 -17180611011 15419027563 -13592496999 11802360514 -10127134003 8658529695 -7296034432 6029230490 -4874089773 3678383248 -2600876416 1730536431 -1091529384 657330875 -380340300 212584011 -115297222 60910738 -31438237 15903305 -7894643 3862010 -1855893 887717 -409840 198938 -82576 46889 -11897 14667 3541 6729 6556 6575\par
\noindent\hangindent=3em\hangafter=1 \makebox[3em][l]{U16}\ignorespaces 3718600943 -7393742077 7264862442 -7045992441 6744072286 -6361491389 5909909046 -5393553887 4838436425 -4272912843 3728387640 -3196484636 2702058272 -2247053109 1824217793 -1464199759 1127312750 -826762385 576275246 -382638633 242988019 -148246203 87266228 -49768900 27583762 -14910650 7879897 -4075496 2079521 -1038141 515077 -247601 122225 -55624 30092 -3136 10924 8587 9716 -1407\par
\noindent\hangindent=3em\hangafter=1 \makebox[3em][l]{V16}\ignorespaces 3728998596 -7410204631 7271019723 -7043153621 6739516744 -6363761534 5923419856 -5419065564 4874794728 -4317884363 3774248515 -3237753802 2738235587 -2278284563 1851169595 -1492397814 1162218038 -863652048 609574054 -409269155 262254391 -161244909 95442913 -54720779 30414503 -16516314 8718537 -4545848 2285629 -1158914 563017 -270162 141140 -48968 45972 11073 36209 23376 38554 39544\par
\endgroup
\twocolumngrid

\clearpage
\onecolumngrid

\SupplementSection{The practical Hamiltonian}{sec:practical}

To resolve a chiral gauge interaction on a modest lattice we need room for light particles below the mirror threshold. Removing the slowdown of Sec.~\ref{sec:scales} lets us give the mirrors energies of order $1/a$. We can also reduce the number of auxiliary fermions. What matters for pairing is how much the orientation of the pairing field can change over a fermion hop. By spacing the rotors farther apart we can use a coarser grid for the auxiliaries.

We construct the Hamiltonian for arbitrary links and solve for its low-energy matter spectrum at fixed flat links. The following sections study gauge field fluctuations. Neither the finite-range approximation nor the scale hierarchy of Secs.~\ref{sec:compact}--\ref{sec:scales} enters this construction.

\subsection{Fields and energy scales}\label{sec:practical-fields}

In each generation the unprimed fermions live on the gauge lattice, the primed fermions on a finer grid and the rotors on a coarser one. We keep the gauge lattice of Sec.~\ref{sec:compact-a}, measuring distances in units of $a$ and momenta and energies in units of $1/a$. The link $U_{x,i}$ takes a fundamental from $x+\mathbf e_i$ to $x$, with $\operatorname{tr}(t^\alpha t^\beta)=\delta^{\alpha\beta}/2$ for the generators. Take $n\ge8$ sites per side, $n$ a multiple of four. Our principal example has $n=32$ and bare coupling $g_0=0.01$. Links and the pairing field are periodic and all fermions antiperiodic in each spatial direction.

For each generation $A=1,2,3$, the two-component fields $\mathrm L,\mathrm R$ transform in $\mathcal R=\mathbf{10}\oplus\overline{\mathbf5}$ and the two-component fields $\mathrm L',\mathrm R'$ in $\mathcal R'=\mathbf1\oplus\mathcal R$. We put $\mathrm L,\mathrm R$ at every gauge site $x$. The primed fermions occupy the four positions
\begin{equation}
 y=x+\eta/4,\qquad \eta_i=\pm1,\qquad \eta_1\eta_2\eta_3=1 .
 \label{eq:pr-grid}
\end{equation}
All four transform at $x$. Together they form a face-centered cubic lattice, with nearest-neighbor steps given by permutations of $(\pm1/2,\pm1/2,0)$. Thus we have $3(60+4\times64)=948$ complex fermion modes per physical site, including spin and all the auxiliaries.

We offset the three rotor lattices so that at most one rotor transforms under a gauge rotation at any given site. For $\mathrm{SU}(5)$, Gauss's law then allows only finitely many rotor representations at fixed link representations (Sec.~\ref{sec:practical-locality}). The nodes of generation $A$ are $c\in\mathcal C_A=4\mathbb Z^3+2\mathbf e_A$ modulo $n$. The pairing field $X_c\in S^9\subset\mathbb C^5$ transforms in the fundamental at $c$. For $n=32$ there are $512$ independent rotors per generation. Each rotor has Hilbert space $L^2(S^9)$ with normalized invariant measure. We keep all angular momenta of the rotors and links.

Write $X=\{X_c\}$ for a configuration of the pairing field, denoted by $\mathcal X$ in the Letter. For fixed links $U$ and fixed $X$ the fermion Hamiltonian is quadratic. For the column $\Psi_A$ of annihilation operators followed by their adjoints write $\mathfrak q_A(h)=\Psi_A^\dagger h\Psi_A/2$ as in Sec.~\ref{sec:matter-c}. An integral operator $K_c$ changes the orientation at one node while rotating the fermions. We choose its coefficient to give a rotor excitation energy $2/a$ on the paired vacuum at flat links before imposing the residual gauge constraint. The Hamiltonian on the Gauss-invariant space is
\begin{equation}
 \begin{aligned}
 aH={}&\frac{g_0^2}{2}\sum_{\ell,\alpha}(E_\ell^\alpha)^2
 +\frac{10}{g_0^2}\sum_p\left(1-\frac15\operatorname{Re}\operatorname{tr}U_p\right)\\
 &+\sum_{A=1}^3\left\{\mathfrak q_A\big(h_A[U,X]\big)
       +2\sum_{c\in\mathcal C_A}(1-K_c)\right\}.
 \end{aligned}
 \label{eq:pr-H}
\end{equation}
Equations~\eqref{eq:pr-h} and \eqref{eq:pr-reset} specify $h_A$ and $K_c$. A normal hopping matrix $b$ enters the particle and hole blocks as $b,-b^T$ in position space, or $b(k),-b^T(-k)$ for a translation-invariant symbol. The upper right block multiplies two creation operators and the lower left is its adjoint. We retain the scalar $-\operatorname{tr}b/2$ and the energy of the filled sea. Subtracting the ground energy separately at each background would change the dynamics of $U$ and $X$.

\subsection{The light fermion and the Dirac mass}\label{sec:practical-branches}

To keep $\mathrm L$ light near zero momentum and lift its doublers, we rotate the mass partner of $\mathrm R$ from $\mathrm L'$ to $\mathrm L$ as the momentum increases. Suppress the generation label. Use $k\in[-\pi,\pi)^3$ on the gauge lattice and $q$ on the primed lattice, in the same units. The primed reciprocal lattice is generated by $4\pi\mathbf e_i$ and $2\pi(1,1,1)$. Each $k$ has four primed images, represented by $k$ and $k+2\pi\mathbf e_i$. Use shortest representatives for $q$ in radial functions. The nearest zone face is at $\sqrt3\pi$, so the radial cutoffs below can extend to 5.

Smooth transitions between momentum regions give rapidly decreasing hopping amplitudes. Here we interpolate in radius, whereas Sec.~\ref{sec:matter-b} used its square. For $u<v$ take $f_{u,v}(r)=1$ up to $u$, zero from $v$ on, and in between
\[
 f_{u,v}(r)=\left[1+\exp\left(\frac{1}{1-t}-\frac1t\right)\right]^{-1},
 \qquad t=\frac{r-u}{v-u}.
\]
At each $k$ define the Dirac mass $\mu$ and mixing angle $\theta$. For $|k|<1.2$ mix $\mathrm L(k)$ with the charged components of $\mathrm L'(q=k)$,
\begin{equation}
 \begin{aligned}
 \theta&=\frac{\pi}{2}\big[1-f_{.5,1.2}(|k|)\big],&
 \mu&=\sqrt{1+\sum_i(1-\cos k_i)^2},\\
 \mathrm B&=\sin\theta\,\mathrm L+\cos\theta\,\mathrm L',&
 \mathrm C&=-\cos\theta\,\mathrm L+\sin\theta\,\mathrm L'.
 \end{aligned}
 \label{eq:pr-rotation}
\end{equation}
For $|k|\ge1.2$ set $\mathrm B(k)=\mathrm L(k)$. Take $\mathrm C(q)=\mathrm L'(q)$ on every charged image outside the rotation. Thus each $k$ gives one $\mathrm B$ and four $\mathrm C$'s. On $(\mathrm B,\mathrm R)$ use the normal matrix
\begin{equation}
 h_{\rm D}(k)=
 \begin{pmatrix}
 -\boldsymbol\sigma\cdot\sin k &\mu I\\
 \mu I &\boldsymbol\sigma\cdot\sin k
 \end{pmatrix},
 \qquad
 h_{\rm D}(k)^2=\left[1+2\sum_i(1-\cos k_i)\right]I ,
 \label{eq:pr-mass}
\end{equation}
where the sine acts component by component. The mass pairs $\mathrm R$ with $\mathrm L'$ near the origin and with $\mathrm L$ at every doubler. On the image $q=k$ the orthogonal field $\mathrm C$ is precisely $-\mathrm L$ for $|k|\le .5$.

We want the light branch $\mathrm C$ to reach the energy of the paired modes just where it starts mixing with $\mathrm R'$. At $r=|q|$ choose
\begin{equation}
 \varepsilon(r)=\int_0^{\min(r,4)}
       \exp\left(-\frac{4t^2}{16-t^2}\right)dt,\qquad
 \Lambda=\varepsilon(4)\simeq1.53527 .
 \label{eq:pr-light}
\end{equation}
The speed is at most one and $\varepsilon(r)=r-r^3/12+O(r^5)$. At identity links $k_i=(2j_i+1)\pi/n$ with $j_i$ integral. The first shell has $r=\sqrt3\pi/n$, giving $\varepsilon\simeq .170$ on side 32. A light pair then fits in the energy window through $.54/a$ used below.

Of the four primed images at small $k$, only $q=k$ enters the rotation in Eq.~\eqref{eq:pr-rotation}. On the other three, $\mathrm C$ remains a primed fermion at large momentum. Section~\ref{sec:practical-assembly} describes how these modes acquire a gap.

\subsection{Interpolating the pairing field}\label{sec:practical-pairing}

To pair the sixteen flavors of $\mathrm R'$ at the primed site $y$ we interpolate the pairing field there. The resulting unit vector $Y(y)$ transforms at $x$ and carries no independent rotor degree of freedom. The average of nearby $X$'s can nearly vanish, so normalizing it could give very different orientations a short distance apart. We adapt the nested interpolation of Sec.~\ref{sec:matter-c} to the new grid, including the paths along which $K_c$ changes an orientation.

On the cover find the cube of side four containing $y$, with corners in $\mathcal C_A$ and lower corner $c_0$. For each $y$ separately, transport the eight orientations from their corners to $x$ in this lift, without fermion boundary signs. Take coordinate steps in order $xyz$, $yzx$, $zxy$ for generations 1, 2, 3 respectively. Different paths on curved links can give different paired vacua even when the individual Hamiltonians are gapped. We therefore keep one order per generation, also in $K_c$, at the cost of a preferred order of axes in each family.

Normally each corner carries one orientation of weight one. During a change at a corner give its old and new values weights $1-t,t$ at time $t\in[0,1]$. For the phases in $K_c$ we also need triangles of three values at one node with barycentric weights, and squares of changes at distinct nodes, each with its own time. Transport all values of a corner by the same path.

In $\mathbb R^{10}$ find the point nearest zero in the affine span of a list of orientations. Call the normalized point the \emph{pole}. For a matrix $M$ with the orientations as linearly independent columns normalize $M(M^TM)^{-1}\mathbf1$, where $\mathbf1$ is the column of ones. We obtain $Y(y)$ by two averages.

\begin{enumerate}
\item For each face of dimension $h=0,1,2,3$ (including vertices and the cube itself) vary $v$ uniformly between $h/4$ and $(h+1)/4$. At every corner of the face retain the orientations with weight greater than $(1-v)/4$. Take the pole of their union, average over $v$ and normalize.
\item Set $b_i=|y_i-c_{0i}-2|/2$. Vary $u$ uniformly from zero to one. Fix every coordinate with $b_i>u$ to the nearer side of the cube, leaving the others free. Average the resulting face directions from step 1 over $u$ and normalize.
\end{enumerate}

Both integrals are finite sums. Sort the breakpoints $1-4w$ for weights $w$ in the first. The $b_i$ are multiples of $1/8$, so eight equal bins suffice in the second. At $y=c_0+(1,1,1)/4$ the vertex $c_0$ contributes $7/8$ and the whole cube $1/8$ before normalization.

Every corner of the selected face contributes since its largest weight is at least $1/3$. Zero weights drop out, so the interpolation on the edge of a triangle or square agrees with that for the corresponding single move. Each list contains at most ten orientations. For fixed links these are linearly independent almost everywhere. On the exceptional sets the pole may be undefined, as for two antipodal orientations. The integral operators depend only on the almost-everywhere prescription.

For nested lists let $\mathbf v,\mathbf v'$ be the nearest points before normalization, with $\mathbf v'$ from the larger list. Orthogonality to $\mathbf v-\mathbf v'$ gives $\mathbf v'\cdot\mathbf v=|\mathbf v'|^2$. Thus even when the points are close to zero the two poles have nonnegative scalar product. In step 1 at most two orientations can be added as $v$ increases. In step 2 at most four nested faces occur, with lists nested by the ordering of the $v$ intervals. An average of $m$ unit vectors with nonnegative mutual scalar products has length at least $1/\sqrt m$ by Cauchy--Schwarz. The two means before normalization therefore have lengths at least $1/\sqrt3$ and $1/2$. Move times enter only through interval lengths, giving bounded piecewise smooth variation even for nearly dependent lists. No such bound follows for link derivatives. On curved links a shared face can give different orientations at different outputs.

\subsection{Quadratic Hamiltonian at general links}\label{sec:practical-assembly}

We separate the choice of paired vacuum from the choice of excitation energies. A primed matrix $\mathcal A$ determines the pairs. At flat links we replace its positive and negative energies in the sector sensitive to $Y$ by $\pm\Lambda$, preserving the occupied subspace. A separate hopping term restores the light dispersion and Dirac mass. To implement this at general links we specify three free symbols, gauge their hops and apply a smooth sign function.

\paragraph{Primed hopping and pairing.}
To lift the primed doublers we need the counterpart on the face-centered cubic lattice of the Wilson kernel of Sec.~\ref{sec:matter-c}. Use
\begin{equation}
 \begin{aligned}
 W(q)&=-1+\frac23\sum_{i<j}\cos l_i\cos l_j
   +\frac{i}{\sqrt3}\sum_{(i,j,k)\ {\rm cyclic}}
       \sigma_i\sin l_i(\cos l_j+\cos l_k),\qquad l=q/2,\\
 W/|W|&=c_W I+2is,\qquad s=\boldsymbol\sigma\cdot\mathbf s,\qquad
 |W|=\sqrt{\tfrac12\operatorname{tr}W^\dagger W},\qquad p=\sqrt{(1-c_W)/2}.
 \end{aligned}
 \label{eq:pr-wilson}
\end{equation}
Here $c_W$ and $\mathbf s$ are real and $s^2=p^2(1-p^2)I$. The unitary factor is well defined since, for $x_i=\cos l_i$,
\[
 3(|W|^2-1)=\sum_{i<j}(x_i-x_j)^2-
 \tfrac13\sum_{(i,j,k)\ {\rm cyclic}}x_i^2(x_j-x_k)^2\ge0 .
\]
Every zero of $s$ away from the reciprocal origin has $c_W=-1$ and $r>5$. If no $\sin l_i$ vanishes, a zero requires all cosines to vanish, giving $r\ge\sqrt3\pi$. Otherwise either all sines vanish or two cosines have opposite unit values. Only the origin has $c_W=1$ among these zeros.

Thus a mass proportional to $p^2$ can lift every doubler. To leave $\mathrm C$ free to disperse up to $r=4$, multiply this mass by $z=1-f_{4,5}(r)$. With $\xi=f_{1.2,2.8}(r)$ use the normal block of $\mathcal A_{\rm hop}$ on $(\mathrm L',\mathrm R')$
\begin{equation}
 \begin{pmatrix} b_{\rm L}&zp^2I\\ zp^2I&b_{\rm R}\end{pmatrix},
 \qquad b_{\rm L}=-\xi\boldsymbol\sigma\cdot\sin q-(1-\xi)s,\qquad
 b_{\rm R}=s\left(1+\frac{(1-z^2)p^2}{1-p^2}\right).
 \label{eq:pr-raw}
\end{equation}
Set $b_{\rm R}=s$ wherever $z=1$, including at $p=1$. For $z<1$ we have $r<5$ and hence $p<1$. We choose the correction so that $z^2p^2 I+(s/p^2)b_{\rm R}=I$ for $p\ne0$. This lets us eliminate $\mathrm L'$ in the gap estimate of Sec.~\ref{sec:practical-flat}. Complete $\mathcal A_{\rm hop}$ with the normal hole block and a Majorana creation block $\xi J$, $J=i\sigma_2$, pairing $q,-q$ of the $\mathrm L'$ singlet, together with its adjoint.

Only the on-site $\mathrm R'$ pairing $\mathcal A_{\rm pair}(Y)$ depends on $Y$. Use zero diagonal blocks and creation block $J\otimes\mathcal N(Y)$ with its adjoint. For an explicit form of the pairing of Sec.~\ref{sec:matter-c} let $d_i$ denote left exterior multiplication by $\mathbf e_i$. On even forms take
\[
 \mathcal N(Y)=\left.\left[\sum_i(Y^i d_i+\bar Y^i d_i^\dagger)\right]
             (d_1+d_1^\dagger)\cdots(d_5+d_5^\dagger)\right|_{\rm even}.
\]
The bases of $\mathbf1,\mathbf{10},\overline{\mathbf5}$ are the empty wedge, $\mathbf e_i\wedge\mathbf e_j$ for $i<j$, and $d_i^\dagger(\mathbf e_1\wedge\cdots\wedge\mathbf e_5)$, respectively. For example, the product of the last five factors sends the empty wedge to the volume form. Hence $\mathcal N(Y)_{F_a s}=\bar Y^a$, the conjugate of the annihilation coefficient in Sec.~\ref{sec:matter-c}. At $Y=\mathbf e_5$ this gives the eight pairs of Sec.~\ref{sec:matter-c}. The matrix is symmetric, unitary and transforms by congruence.

\paragraph{Choosing the excitation energies.}
On curved links an eigenvalue of $\mathcal A$ could cross zero. To keep the assigned energy continuous we smooth the sign near zero,
\[
 S_\gamma(x)=\operatorname{sgn}(x)\big[1-f_{0,\gamma}(|x|)\big],\qquad
 S_\gamma(0)=0,\qquad \gamma=.04 .
\]
At flat links the singular values of $\mathcal A$ on the block sensitive to $Y$ are at least $.05$ (Sec.~\ref{sec:practical-flat}). Smoothing inside $|x|<.04$ thus leaves the sign unchanged on this block. Multiplying the sign by $\Lambda$ assigns its excitations the energy $\Lambda/a$. The Dirac branch in Eq.~\eqref{eq:pr-mass} has a separate minimum $1/a$.

We apply $S_\gamma$ to the eigenvalues of $\mathcal A$. To exclude the modes participating in Eq.~\eqref{eq:pr-rotation} from this term use a multiplier $G$ equal to $g(q)=1-f_{1.2,3.9}(r)$ on charged $\mathrm L'$ and to one on the other primed particles. Its hole block is the complex conjugate in position space, with a plus sign.

The only nonzero terms of $D$ are the following normal blocks and their hole completions. Put $h_{\rm D}$ of Eq.~\eqref{eq:pr-mass} on $(\mathrm B,\mathrm R)$. At flat links the sign term already contributes to $\mathrm C(q)$ for $1.2<r<4$. We subtract this contribution to recover the dispersion~\eqref{eq:pr-light}. On $\mathrm C(q)$ take
\begin{equation}
 -\varepsilon(r)\boldsymbol\sigma\cdot\widehat{\mathbf n}(q)
 -\Lambda\, g(q)^2 S_\gamma(b_{\rm L}),\qquad
 \widehat{\mathbf n}(q)=
 \frac{\xi\hat q+(1-\xi)\widehat{\mathbf s}}
 {|\xi\hat q+(1-\xi)\widehat{\mathbf s}|},\qquad 0<r<4 .
 \label{eq:pr-residual}
\end{equation}
Hats denote unit vectors. The components of $\mathbf s$ have the signs of the corresponding $q_i$ in the transition interval. Use the continuous limit at zero and set this block to zero for $r\ge4$. Its two terms cancel to all orders at $4$ since $g=1$, $b_{\rm L}=-s$ and $|s|>\gamma$ there.

\paragraph{Coupling to the gauge links.}
To insert links we first return all three symbols $\mathcal A_{\rm hop},G,D$ to the original fields. In $D$ undo the rotation~\eqref{eq:pr-rotation} on both indices, retaining the resulting $\mathrm L$--$\mathrm L'$ hops. Then transform the four primed images to the four positions attached to each integer site. A normalized primed wave is $e^{iq\cdot y}/\sqrt{4n^3}$, so use the unitary with columns $e^{iq\cdot\eta/4}/2$ indexed by $q$ and rows by $\eta$. For holes conjugate the columns at exactly opposite momenta $-q$. Across a primed zone boundary a reciprocal shift multiplies a column by a common phase since differences of primed positions are lattice vectors. The conjugated column at $-q$ picks up the same phase, so the transformed symbol is unchanged.

For any resulting symbol $B(k)$ the hop from $x+d$ to $x$ has coefficient
\[
 B_d=\int_{[-\pi,\pi)^3}\frac{d^3k}{(2\pi)^3}\, e^{-ik\cdot d}B(k).
\]
To form $\mathcal W_U[B]$, insert for each $d\in\mathbb Z^3$ the mean transport from $x+d$ to $x$ over the six orders of coordinate blocks, in the appropriate representation, conjugated for holes. The reverse hop uses the adjoint. Singlets and $d=0$ require no transport. Sum on the cover with antiperiodic continuation of the input. The smooth symbols give absolutely convergent sums. Distinct windings enter separately even for identical endpoints on the torus. Keeping only the shortest image would change the response to a flat holonomy.

The prescription for the quadratic matrix in Eq.~\eqref{eq:pr-H} is now
\begin{equation}
 \mathcal A=\mathcal W_U[\mathcal A_{\rm hop}]+\mathcal A_{\rm pair}(Y),
 \qquad
 h_A[U,X]=\mathcal W_U[D]+\Lambda\,\mathcal W_U[G]S_\gamma(\mathcal A)\mathcal W_U[G].
 \label{eq:pr-h}
\end{equation}
The second term of $h_A$ acts only on primed fields. At flat links $z=0$ for $r<4$, so charged $\mathrm L'$ decouples from $\mathrm R'$ there. Where $g\ne0$ on this interval $\mathrm C=\mathrm L'$, and the subtraction in Eq.~\eqref{eq:pr-residual} cancels the sign contribution exactly. We take the unitary factor in Eq.~\eqref{eq:pr-wilson} before gauging, while $S_\gamma(\mathcal A)$ uses the actual finite-box matrix. A derivative with respect to the links acts also on this function.

\subsection{Rotor motion and the phase of the paired vacuum}\label{sec:practical-motion}

We want $K_c$ at flat links to act like the $s$-wave projector $P_c$ on the amplitude multiplying the paired vacuum. A change of orientation at $c$ must therefore carry the vacuum along with it. As in Sec.~\ref{sec:matter-d}, two sequences of moves can bring us to the same configuration of the pairing field with different vacuum phases. We choose a phase for each move so that at flat links the final vacuum is independent of the path, even when the holonomies leave no constant orientation invariant.

For a move $e:X\to\widetilde X$ changing only $X_c$, interpolate as in Sec.~\ref{sec:practical-pairing}. At fixed links define
\begin{equation}
 P=\tfrac12[1-S_\gamma(\mathcal A)],\qquad
 \frac{d\mathcal V}{dt}=\mathfrak q_A([\partial_t P,P])\,\mathcal V,
 \qquad \mathcal V(0)=I .
 \label{eq:pr-transport}
\end{equation}
In an eigenbasis of $\mathcal A$, obtain $\partial_tP$ by multiplying each entry of $\partial_t\mathcal A$ between eigenvalues $u,v$ by $-[S_\gamma(u)-S_\gamma(v)]/[2(u-v)]$, using the limit for $u=v$. The lift acts on primed fields alone. Write $\mathcal V(e)=\mathcal V(1)$. At flat links this is Kato transport~\cite{Kato} on the gapped sector sensitive to $Y$. For arbitrary links $P$ need not be a projector, but the generator remains skew-Hermitian. On a triangle or square $f$ with oriented coordinates $t_1,t_2$ define the real flux
\begin{equation}
 \Phi(f)=\frac{i}{2}\int_f
     \operatorname{Tr}\big(P[\partial_1 P,\partial_2 P]\big)\,dt_1dt_2 .
 \label{eq:pr-curv}
\end{equation}
The trace covers primed particle and hole indices, with $1/2$ compensating the doubling. At flat links the paired vacuum acquires phase $\exp[i\Phi(f)]$ on going around the boundary. To see the sign, set $B_j=[\partial_j P,P]$ on the moving block. There $P$ is a projector, and the vacuum expectation of $\mathfrak q_A(B_j)$ is $\operatorname{Tr}(PB_j)/2=0$. The curvature is
\[
 -i\langle[\mathfrak q_A(B_1),\mathfrak q_A(B_2)]\rangle
 =\tfrac i2\operatorname{Tr}\big(P[\partial_1P,\partial_2P]\big).
\]

To assign a phase to an open move choose independent uniform reference orientations $Z$ and a uniform ordering of the nodes in this generation. Let $p_X$ replace $Z$ by $X$ one node at a time in this order. Compare $p_X$ followed by $e$ with $p_{\widetilde X}$. Move $e$ backwards past all replacements later than $c$, using one square per interchange. Combine the two changes at $c$ using the triangle of its values in $Z,X,\widetilde X$. Orient the resulting strip of faces with boundary $p_X+e-p_{\widetilde X}$. Average the sum of their fluxes over references and node orderings as a real number, without reduction modulo $2\pi$. Call the result $\beta(e)$ and put $\alpha(e)=[\beta(e)-\beta(-e)]/2$, where $-e$ reverses $e$.

The rotor integral in Eq.~\eqref{eq:pr-H} is
\begin{equation}
 (K_c\psi)(\widetilde X)=
 \int dX_c\,e^{-i\alpha(e)}\mathcal V(e)\,\psi(X),
 \qquad X_d=\widetilde X_d\quad(d\ne c),
 \label{eq:pr-reset}
\end{equation}
with normalized sphere measure. Reversal takes the unitary kernel to its adjoint. Integration gives a Hermitian contraction, hence $1-K_c\ge0$. We assume neither idempotence nor mutual commutation of the $K_c$ on general states.

\subsection{Spectrum at flat links}\label{sec:practical-flat}

For flat links a frame on the cover removes the link matrices at the price of twisted boundary conditions. The commuting holonomies just shift the momentum grid in each weight space for the free hops. Two effects could still spoil the spectrum. Variation of $Y$ could close the gap of $\mathcal A$ where the sign is needed, and phases around closed sequences of moves could obstruct free motion of the rotors.

\paragraph{The gap before assigning excitation energies.}
We need a gap larger than $\gamma$ on the block containing all $\mathrm R'$ and the $\mathrm L'$ modes with $r\ge4$. This is the only block sensitive to $Y$. As in Sec.~\ref{sec:matter-c} rotate hole spins by $J$ and negate the hole output rows. Pairing then acts on $\mathrm R'$ by the skew unitary $T$ with off-diagonal blocks $\mathcal N(Y),-\mathcal N(Y)^\dagger$. Eliminating $\mathrm L'$ will leave two contributions, one from each eigenspace of $T$. To keep them from canceling we bound their normalized overlap by half the norm of a commutator. This measures the effect of taking a nearest-neighbor step before pairing instead of afterwards. We show
\begin{equation}
 \tfrac12\|[W,T]\|<.993 .
 \label{eq:pr-chord}
\end{equation}

To verify it, label each of the eight bins of Sec.~\ref{sec:practical-pairing} by its spatial face, identified by the corners in a common lift. Flatness ensures a common orientation for a shared face. For neighbors $y,y'$ let $m,m'$ count the bins per face. Sum the unit face vectors with these coefficients to obtain vectors along $Y(y),Y(y')$. Rescale the second sum by $\|m\|_2/\|m'\|_2$ to give the two coefficient lists equal norm. Call the resulting vectors $a_1,a_2$. Their lengths need not be equal. A lower bound $d\ge0$ on the directional cosine follows if
\[
 2a_1\cdot a_2-d(|a_1|^2+|a_2|^2)\ge0.
\]
Collect the coefficient of each distinct off-diagonal scalar product and minimize independently over $[0,1]$ for nested faces and $[-1,1]$ otherwise. Find the largest passing $d$ by bisection on $[0,1]$. Then $c_{yy'}=\sqrt{2-2d}$ bounds $|Y(y)-Y(y')|$ and hence $\|T(y)-T(y')\|$.

For positive weights $w_y$ the bound on $\|[W,T]\|$ is
\[
 \max_y\lambda_{\max}\sum_{y'\sim y}
  c_{yy'}\,\frac{w_{y'}}{w_y}
  \left[\frac{I}{\sqrt{24}}+
  \frac{\boldsymbol\sigma\cdot\widehat{(y'-y)}}{6}\right].
\]
The bracket is the absolute value of the hop in Eq.~\eqref{eq:pr-wilson}. Apply Cauchy--Schwarz with its square root and reciprocal weight ratios at the two ends. The column estimate reverses the Pauli vector, preserving the largest eigenvalue. Reduce $4(y-2\mathbf e_A)$ modulo 16 to nearest representatives, take absolute values and sort in increasing order. For the twenty triples from $\{1,3,5,7\}$ use weights in lexicographic order
\[
\begin{split}
 (&4056,6100,7576,7972,8244,9171,9242,10000,9242,7972,\\
  &7900,9230,10000,9230,9171,7576,7900,8244,6100,4056).
\end{split}
\]
Signed permutations suffice since $\lambda_{\max}(hI+\boldsymbol\sigma\cdot\mathbf v)=h+|\mathbf v|$. The twelve bonds at each triple give a maximum below $.99214$ after division by two. For example, first round the ratio of count norms down to a multiple of $10^{-9}$. On this grid round $d$ down and $c_{yy'}$ up, using the smaller chord bound from the two orientations. Round $1/\sqrt{24},1/\sqrt{72}$ up (step components $0,\pm1$ in half units). This proves Eq.~\eqref{eq:pr-chord} also on move faces.

To pass to the polar part write $W=U_1H_1$ and $TWT^\dagger=U_2H_2$ with $U_i$ unitary and $H_i\ge I$. For $F=I-U_1^\dagger U_2$ and $B=W-TWT^\dagger$,
\[
 H_1F+FH_2=U_1^\dagger B-B^\dagger U_2 .
\]
Multiply by $e^{-tH_1}$ and $e^{-tH_2}$ on the left and right and integrate from zero to infinity. This gives $\|[W/|W|,T]\|=\|F\|\le\|B\|$.

We now eliminate the $\mathrm L'$ input. For inputs $u,v$ on $\mathrm L',\mathrm R'$ with $u=0$ below $r=4$, put $w=Tv$ and $\tau=s/p$ ($I$ at $p=0$). The outputs of the rotated matrix satisfy
\[
 a_{\rm L}=-su+zp^2v,\quad a_{\rm R}=zp^2u+b_{\rm R}v+w,\quad
 zp a_{\rm L}+\tau a_{\rm R}=pv+\tau w .
\]
The last equality uses the correction in $b_{\rm R}$. On the $\pm i$ eigenspaces of $T$ the resulting map on $v$ acts by the unitaries $p\pm i\tau$. The overlap of their images is bounded by $.993$ since $(p-i\tau)^2=-W/|W|$ and the commutator with $T$ multiplies the off-diagonal block by $\pm2i$. Thus the squared norm of this combination is at least $(1-.993)\|v\|^2=d_0(\|v\|^2+\|w\|^2)$ with $d_0=.0035$.

To recover a bound on $u$, subtract this squared norm from that of the outputs. At each momentum and spin the remainder has matrix $I-b^\dagger b\ge0$, $b=(zp,\tau)$, since $bb^\dagger=1-(1-z^2)p^2$. Its first component acting on the outputs is $-s(u+zw)$, so by Cauchy--Schwarz the remainder is at least $s^2|u+zw|^2/(1-z^2p^2)$, or $|u+w|^2$ directly at $z=p=1$. Add $d_0|w|^2$ and minimize over $w$. The inverse coefficient of $|u|^2$ satisfies
\[
 \frac{1-z^2}{s^2}+z^2\left(\frac1{p^2}+\frac1{d_0}\right)\le400
 \qquad(r\ge4),
\]
omitting the first term at $z=1$. With $d_0\|v\|^2$ still available, this gives a lower bound $.05>\gamma$ on every singular value of this block.

For the scalar estimates, $p^2\ge1/2$ at $r\ge4$. Indeed, positive real part of $W$ would require all cosines to have the same sign. Shift all $l_i$ by $\pi$ if necessary and take $|l_i|\le\pi/2$. Then $1-x_i\ge4l_i^2/\pi^2$ and $\sum_{i<j}x_ix_j\le\sum_i x_i\le3-16/\pi^2<3/2$, a contradiction. On $4\le r\le5$, write $W=hI+i\boldsymbol\sigma\cdot\mathbf v$ and put $b_*=\max|l_i|$. At the maximizing index,
\[
 |v_i|\ge\frac{2\sin b_*}{\sqrt3}
 \cos\sqrt{\min\left\{b_*^2,\frac{2.5^2-b_*^2}{2}\right\}} .
\]
This follows by convexity of $\cos\sqrt{x}$, bounding $(l_j^2+l_k^2)/2$ in two ways. For $2/\sqrt3\le b_*\le1.8$, $\sin b_*>.91$ and all $x_i>-.23$, giving $|v_i|>.132$, $|h|<1.28$. Otherwise $|v_i|>.224$, $|h|\le5/3$. Thus $|s|^{-2}=4(1+h^2/|\mathbf v|^2)<400$. Replacing $2.5$ by 2 with $b_*\ge.6/\sqrt3$ gives $|s|>.044$ on $1.2\le r\le4$. Since $\mathbf s\cdot\sin q\ge0$ wherever $\xi>0$, the $\mathrm L'$ singlet on this interval has squared energy at least $.044^2(1-\xi)^2+\xi^2>\gamma^2$. Below $1.2$ it has unit Majorana mass. The charged low-momentum block can be soft but is independent of $Y$.

\paragraph{Consistency of the phases.}
For the average over strips to cancel the vacuum phase around each face, we need zero real flux on every closed surface of move faces. Integrality in units of $2\pi$ alone would not suffice. On the block sensitive to $Y$, $P$ is now an occupied-state projector. The curvature integral of its vacuum line on a closed surface is quantized, hence constant under gapped deformations. All other blocks have zero move derivatives.

At trivial gauge holonomy we deform any finite closed surface of moves with generic orientations to a point. The interpolation uses at most six orientations on a proper spatial face and at least eight on a full cube. We exploit this difference to put the two kinds of face vectors in orthogonal subspaces and then bring them to a common point. Project all the node orientations onto a common real six-plane in $\mathbb R^{10}$ by scaling their perpendicular components continuously to zero and normalizing. We may first apply a common, arbitrarily small linear deformation so the limiting projection before normalization is a generic surjection onto the plane. Until the endpoint the linear map is invertible and all lists retain their ranks. Each proper spatial face uses at most six orientations which remain independent at the endpoint. Each full cube uses at least eight whose normalized projections affinely span the plane. The poles have limits by expanding their algebraic formula in the scale factor. Full-cube poles are then perpendicular to the plane since they are perpendicular to differences of the projected orientations. Proper-face poles lie in the plane.

The full-cube means now lie on a common $S^3$. Choose a point on this sphere whose antipode misses their images, possible since these are finitely many piecewise Lipschitz images of at most two parameters. Deform each mean to this point by normalized linear interpolation. Then rotate all proper-face means to that point by a common angle. Throughout, nested faces have nonnegative scalar products and shared faces agree. Thus Eq.~\eqref{eq:pr-chord} holds until the surface becomes constant, proving zero flux.

For finite-order holonomies pass to a finite cover with trivial gauge holonomy. In a frame with unit links the copies of a node orientation can differ by holonomies. The contraction still works since each cube has distinct nodes modulo $n$, and genericity is needed only within each list. To compare fluxes, return to the pullback of the original gauge, with identical pairing on every sheet. Before particle--hole doubling decompose the permutation representation of the sheets over the reals so that pairing acts by the identity on the replica indices. A one-dimensional sector changes only the boundary signs. Each two-dimensional sector gives two replicas with planar boundary rotations. Vary their angles continuously to zero. The gap estimate is unchanged at shifted momenta, so the quantized flux is constant. Taking angles zero or $\pi$ proves equality of single-copy fluxes for different boundary signs as well. Even a static Weyl zero causes no jump since the trace with $S_\gamma$ is continuous and those modes have zero move derivatives. The cover flux is therefore its degree times the base flux, which must vanish. Approximation in a common maximal torus by finite-order holonomies extends this result to all flat links by continuity for generic orientations.

Now use the same reference and node order for all edges of a face $f$. Their strips together with the reversed face close up, so $\sum_{e\in\partial f}\alpha(e)=\Phi(f)$ after averaging and antisymmetrizing. The corrected transport~\eqref{eq:pr-reset} therefore has trivial holonomy on the paired vacuum line. Indeed any closed sequence reduces to triangles and squares by interchanging moves on distinct nodes and merging consecutive changes at one node.

\paragraph{The resulting spectrum.}
Starting from a generic reference configuration, choose the paired vacuum for almost every $X$ by this path-independent transport. In Eq.~\eqref{eq:pr-reset} the kernel now carries the chosen vacuum at $X$ to the chosen vacuum at $\widetilde X$. Thus for a wave function $f(X)|\Omega(X)\rangle$, $K_c$ acts on $f$ as the projector $P_c$ that averages over $X_c$. A constant wave function in this basis has zero rotor energy. Before the residual gauge projection the first rotor excitation costs $2/a$. At identity links a nonconstant function of one rotor alone cannot be a singlet, since $\mathrm{SU}(5)$ acts transitively on its sphere. With the fermions in their vacuum a first singlet excitation, $X_c^\dagger X_d$ for $c\ne d$, costs $4/a$. At fixed $X$, Eqs.~\eqref{eq:pr-residual} and~\eqref{eq:pr-h} give the charged branch energy $\varepsilon(r)/a$ through $r=4$, assign $\Lambda/a$ to the paired modes and decoupled singlet, and retain the massive dispersion~\eqref{eq:pr-mass}. The filled sea energy is independent of $X$. The generator in Eq.~\eqref{eq:pr-transport} vanishes on the light block. The rotor Hamiltonian therefore acts on the amplitudes of light excitations just as it does on the vacuum amplitude. Exciting the pairing-dependent block costs at least $\Lambda/a$ since the rotor energy is nonnegative. Thus at fixed flat links all matter excitations below $1/a$ are built from the desired branch.

Imposing invariance under gauge transformations preserving the flat connection does not raise the ground energy. Diagonalize the holonomies. Away from Weyl zeros the vacuum is unique and isolated. Its Cartan weight is locally constant since dominated convergence in the sphere integrals gives strong continuity of the bounded matter Hamiltonian and the local gap gives strong continuity of the vacuum projector. A zero requires the three holonomy phases of a weight to cancel the three antiperiodic signs. These loci have codimension three and connected complement. At trivial links the unique vacuum is an $\mathrm{SU}(5)$ singlet, so its weight is zero throughout this complement. At a crossing set aside the pure $\mathrm L$ zero modes and fill one common spin state across each complete zero multiplet. This preserves the Cartan weight of the neighboring sea, which fills one spin per color, and spans a line under the stabilizer. The stabilizer is connected with the same maximal torus, so the line is invariant. Electric derivatives and plaquette fluctuations enter as soon as the links are dynamical.

\subsection{Gauge invariance and locality}\label{sec:practical-locality}

The phase prescription involves reference orientations throughout the box. We check that it respects Gauss's law and that distant references have rapidly decreasing effects. The corner orientations transform together at each output and their interpolation is equivariant. Gauge transformations conjugate $\mathcal A$ and $P$ on the doubled space. Since the gauge rotations are independent of move times, the lift transforms covariantly and the trace in Eq.~\eqref{eq:pr-curv} is invariant. The reference measure is invariant under independent rotations. Thus the Hamiltonian commutes with local Gauss transformations. The electric energy is self-adjoint and nonnegative. All other terms are bounded and Hermitian at finite volume, giving unitary evolution on the physical space without an admissibility cut.

For $\mathrm{SU}(5)$ the finite-volume physical spectrum is discrete even with untruncated rotors. In a spectral subspace of the electric energy below a fixed cutoff, every link Casimir is bounded. At each site Gauss's law then allows only finitely many representations of the single possible rotor, since the fermion space is finite. Each occurs with finite multiplicity in $L^2(S^9)$ since $S^9=\mathrm{SU}(5)/\mathrm{SU}(4)$. Thus the physical electric operator has compact resolvent, a property preserved by bounded perturbations. For the Standard Model subgroup the orbit structure changes (Secs.~\ref{sec:prwind-subgroup} and~\ref{sec:prwind-pulse}).

To check locality, truncate hopping paths at length $b$ and approximate $S_\gamma$ by an odd polynomial of degree at most $b$ on an interval strictly containing all spectra of $\mathcal A$. Fourier decay of the smooth symbols and Chebyshev approximation of the smooth sign give errors decreasing faster than any inverse power of $b$. This also holds for the first matrix derivative. Multiply the scalar approximation error by a smooth cutoff supported inside the interval and equal to one near the spectra. Its Fourier transform decreases rapidly with $b$ in every polynomially weighted $L^1$ norm, since Chebyshev convergence holds with all scalar derivatives. Differentiating an exponential costs one power of Fourier time, independently of matrix size. Each quadratic row together with its adjoint thus has a local approximation of radius $O(b^2)$ with the same rapid convergence in Fock norm by its fixed rank.

A move derivative of the approximated $P$ has support within $O(b^2)$ of the moving node since each product contains a differentiated on-site pairing. The same holds for the generator in Eq.~\eqref{eq:pr-transport}. On doubling $b$ the difference has rank $O(b^6)$, so the errors are summable even in trace norm. This controls the Fock lift by Sec.~\ref{sec:matter-c} and the unitary transport by integration. On a two-node square the commutator in Eq.~\eqref{eq:pr-curv} vanishes for approximants with disjoint supports. Thus the exact square flux decays faster than any power of the separation. Omit distant squares and use the local approximants on the remaining faces. Only nearby references and their relative order enter, with uniform distribution independent of volume. Phase exponentiation and normalized sphere integration preserve the rapid decay of errors for the full $K_c$. These estimates concern derivatives along moves. They give no uniform bound on link derivatives when the transported orientations approach linear dependence.

For a propagation bound decompose each interaction into successive differences at doubled radii. Counting all centers touching a given site costs only a polynomial in the radius. Thus the sum of norms over terms touching that site with diameter at least $R$ decreases faster than any inverse power of $R$. The same bound holds for the sum over terms touching two given sites separated by $R$. The interaction picture for the electric energy acts separately on each link, preserving norms and supports. Thus both decay conditions in Appendix~A of Ref.~\cite{KuwaharaSaito} hold with arbitrarily large powers. The resulting Lieb--Robinson bound for bounded local even observables has a linear cone. Taking the slope larger than the velocity in that bound, we can absorb its powers of time and logarithms of distance and obtain any prescribed inverse power of the separation outside the cone.

To apply the proof to fermions, evolve an even operator and allow an arbitrary local operator at the other end of the commutator. They commute on disjoint supports. The local approximation used in the proof averages over unitaries on the exterior. For an even operator this gives an even operator on the interior, as one sees by ordering the exterior fermion modes first. One may first use finite bosonic cutoffs commuting with the electric energy and take the strong limit in the interaction-picture expansion since the estimates are independent of local dimension. The cone velocity can depend on the power. This argument does not determine how close the signal velocity is to one at the wavelengths of the experiment.

\SupplementSection{Dynamics of the pairing field}{sec:prrotor}

At flat links each excited rotor on the paired vacuum costs $2/a$ before the residual gauge projection. The gauge wave and fermion pair studied in Sec.~\ref{sec:prwave} have energies near $0.5/a$. A light rotor or mirror in this window could complicate the measurement. Changing one $X_c$ moves pairs at as many as $8\times256=2048$ primed sites. Even at $g_0=.01$, small losses of overlap at these sites could combine to inhibit the motion. Moreover, the electric energy of the sea could favor alignment of neighboring rotors. We estimate both effects and look for order and for appreciable scalar spectral weight through $.54/a$ on the $32^3$ lattice. As a check we also estimate the response of a single rotor when we deliberately lower its energy into this window. We set $a=1$.

\subsection{An effective Hamiltonian for the rotors}\label{sec:prrotor-model}

A rotor explores the whole sphere even at zero coupling. To retain this motion we project onto a trial fermion vacuum for each configuration of links and rotors and average over weak gauge fluctuations. We obtain a potential for the pairing field and an amplitude for replacing one rotor orientation. We work in Coulomb gauge near the trivial connection and form singlets under the remaining common color rotation. Write $U_\ell=\exp(i B_\ell^\alpha t^\alpha)$ with generators normalized as in Sec.~\ref{sec:practical-fields}. For nonzero $k\in(2\pi/n)\mathbb Z^3$ in the gauge zone set $v_i=e^{ik_i}-1$, $\omega_k=|v|$, and define longitudinal and transverse projectors $\Pi_L=vv^\dagger/\omega_k^2$, $\Pi_T=I-\Pi_L$. In unitary Fourier normalization the free transverse vacuum gives a Gaussian measure with covariance
\begin{equation}
 \big\langle B_i^\alpha(k) B_j^\beta(k)^*\big\rangle
 =\delta^{\alpha\beta}\frac{g_0^2}{2\omega_k}(\Pi_T)_{ij}.
 \label{eq:pro-gauss}
\end{equation}
We omit the spatial zero mode from this average. Its excitations can screen a single rotor (Sec.~\ref{sec:prrotor-screen}). In the sea we keep the link dependence of the interpolated orientation $Y_y(B)$ at primed site $y$ from Sec.~\ref{sec:practical-pairing}, with one path order per generation. Here we neglect the link dependence of the hoppings. Its derivative contributes at the same order in $g_0$ as that of $Y$, so below we test this approximation separately for longitudinal fluctuations.

\lead{Response of the paired vacuum}
The overlap of nearby vacua controls both the electric energy and the amplitude for a rotor move. With only on-site pairing, the pairing signs $S,S'$ for orientations $Y,Y'$ on the 64 particle and hole components of $\mathrm R'$ satisfy $SS'+S'S=2(Y\cdot Y')I$ with the real scalar product. The absolute vacuum overlap is $|\det[(I+SS')/2]|^{1/4}=[(1+Y\cdot Y')/2]^8$, the fourth root accounting for particle-hole doubling and conversion from probability to amplitude. Thus the squared norm of the variation perpendicular to the vacuum is $4|\delta Y|^2$.

Hopping reduces this response and makes it depend on the wavelength of the perturbation. At uniform $Y$ and identity links let $P_-$ project onto the negative eigenvalues of $\mathcal A$ in the sector sensitive to $Y$. For a tangent perturbation the squared norm becomes
\begin{equation}
 \frac14\operatorname{Tr}\big[(\delta P_-)^2\big]
 =\frac12\sum_{e_i>0,\,e_j<0}
 \frac{|\langle i|\delta\mathcal A_{\rm pair}|j\rangle|^2}{(e_i-e_j)^2}
 =4\sum_q M(q)|\delta Y(q)|^2 .
 \label{eq:pro-metric}
\end{equation}
Differentiating the eigenvector equation gives the middle sum over eigenstates of $\mathcal A$ with eigenvalues $e_i$. To obtain the response $M(q)$ relative to on-site pairing, use antiperiodic primed momenta separated by the periodic transfer $q$. The representation $\Delta^{-2}=\int_0^\infty t e^{-t\Delta}dt$ for $\Delta=e_i-e_j$ permits Fourier convolution at each $t$. With 32 Gauss--Legendre points in $x\in[-1,1]$ and $t=4(1+x)/(1-x)$ we find $M(q)$ between $.258$ and $.371$ to three decimal places, with mean $.278$. This calculation concerns a uniform background. In the rotor model we extrapolate to disordered configurations by using $.30$ for all $q$. This gives a local metric of strength $\kappa=4\times .30$.

\lead{Electric energy and overlap}
Following the gauge field exactly would minimize the fermion energy but cost electric energy. We let the sea follow a fraction $d$ of the transverse field, using $Y_y^{(d)}=Y_y(dB)$. For one oscillator the electric cost scales as $d^2$. The perpendicular vacuum derivative creates a pair of energy $2\Lambda$, so by Eq.~\eqref{eq:pro-gauss} the mismatch costs $(2\Lambda/\omega_k)(1-d)^2$ in the same units. The sum favors $d=2\Lambda/(2\Lambda+\omega_k)$. A rotor move, however, transports the pairs at the full field. Following only part of the field can therefore reduce the overlap after a move. We take a common $d=.8$ and vary it below.

Gauge covariance requires following longitudinal displacements in full. To sum the squared link derivatives at fixed $X$, take independent standard Gaussian components $\xi$ on links and colors and put $\zeta=(\Pi_L+d\Pi_T)\xi$, counting zero momentum as transverse here. The mismatch and electric (Born--Huang) energies per rotor cube $C$ sum to
\begin{equation}
 \kappa\sum_{y\in C}\left\langle
 2\Lambda |Y_y(B)-Y_y^{(d)}|^2
 +\frac{g_0^2}{2}\left|\left.\frac{d}{du}Y_y(dB+u\zeta)\right|_{u=0}\right|^2
 \right\rangle_{B,\xi}.
 \label{eq:pro-cost}
\end{equation}
For a replacement $X\to\widetilde X$ at one corner, transport $Y_y(B)$ to $\widetilde Y_y(B)$ by the shortest rotations in the planes of consecutive orientations along the path of Sec.~\ref{sec:practical-pairing}. This rotation $R_y$ implements Kato transport for on-site pairing. The sea starts at $Y_y^{(d)}$, so it can miss its target after transport. Exponentiating the quadratic change in overlap gives the estimated loss of amplitude from one cube,
\begin{equation}
 1-\left\langle\exp\left[-\frac{\kappa}{2}
  \sum_{y\in C}|R_yY_y^{(d)}-\widetilde Y_y^{(d)}|^2\right]\right\rangle_B .
 \label{eq:pro-loss}
\end{equation}
For $d=1$ the loss vanishes.

\lead{Matching}
To avoid a gauge average at every Monte Carlo step, we fit Eq.~\eqref{eq:pro-cost} by a function $V_C$ of the eight corner orientations and Eq.~\eqref{eq:pro-loss} by $[L_C(X)+L_C(\widetilde X)]/2$. Exponentiating this fitted first-order loss and multiplying the factors from adjacent cubes gives the Hamiltonian per generation
\begin{equation}
 H_X=\sum_C V_C+2\sum_c(1-D_c P_c D_c),\qquad
 D_c(X)=\exp\left(-\frac12\sum_{C\ni c} L_C(X)\right),
 \label{eq:pro-model}
\end{equation}
where $P_c$ averages $X_c$ uniformly over $S^9$. Setting $V_C=L_C=0$ recovers the flat-link rotor dynamics.

The interpolating poles are sensitive to near linear dependence of the eight orientations. We therefore use the untransported real Gram matrix $F_{ij}=X_i\cdot X_j$ and a regularized inverse $J_F=(F+.002I)^{-1}$. With $\mathbf1$ the column of eight ones, put $T=\operatorname{tr}J_F$, $h=(\mathbf1^TJ_F\mathbf1)^{-1}$ and $u=h|J_F\mathbf1|^2$. Use $j=1,2,3$ for edges, face diagonals and body diagonals. Let $m_j,s_j$ average $F_{il},F_{il}^2$, respectively, over pairs at separation $4\sqrt j$, $\bar s$ average $F_{il}^2$ over all distinct pairs and $w$ average $1.02/(1.02+F_{il})$ over edges. Form the linear combinations in Table~\ref{tab:pro-fit}, setting negative values to zero and capping $L_C$ at four.

\begin{table}[htb]
\caption{Fits to the energy $V_C$ and the loss of amplitude $L_C$ for one rotor cube in Eq.~\eqref{eq:pro-model}. Add the contributions from both halves of the table before imposing the indicated limits. The two rows use different scales.}
\label{tab:pro-fit}
\centering
\begin{tabular}{crrrrrrr}
\hline\hline
 & $1$ & $m_1$ & $m_2$ & $m_3$ & $s_1$ & $s_2$ & $s_3$\\
\hline
$10^3 V_C$ & $18.0833$ & $5.26398$ & $-44.9871$ & $-7.18949$ & $16.0464$ & $123.241$ & $31.3967$\\
$10^5 L_C$ & $23.9079$ & $-32.9866$ & $-47.9887$ & $-14.7059$ & $188.407$ & $329.348$ & $111.616$\\
\hline
 & $w$ & $T$ & $u$ & $T^{3/2}$ & $Th$ & $uh$ & $T\bar s$\\
\hline
$10^3 V_C$ & $52.5536$ & $.466871$ & $4.60928$ & $.235733$ & $-3.13632$ & $-15.0422$ & $-.391170$\\
$10^5 L_C$ & $11.7335$ & $-5.30730$ & $9.10288$ & $1.24242$ & $3.67447$ & $10.9902$ & $-23.4913$\\
\hline\hline
\end{tabular}
\end{table}

We used $9000$ independent draws of $(B,\xi)$ with $xyz$ transport and $40$ pairs of configurations per draw. Make each pair from nine vectors, replacing the orientation at $c_0+(4,4,4)$ by the ninth. Use independent uniform orientations for $70\%$ of draws. To sample nearly aligned or nearly orthogonal configurations, respectively, add a fixed vector of length $1$, $2.5$ or $4$ to independent standard Gaussian ten-vectors, or independent Gaussian noise of component width $.25$, $.12$ or $.02$ to a uniform orthonormal frame ($5\%$ per choice). Normalize and in half of each such sample replace the ninth by a fresh uniform orientation.

In lexicographic order take alternate primed sites with double weight, switching parity between pairs. Use a forward difference of step $.00025$, $\Lambda=1.5352$ in the fit and two equal time steps per change of a face pole. Fit the energy at both endpoints and the loss once per pair by least squares. To limit the influence of rare large derivatives multiply residuals by $(10+T)^{-1.9}$ before squaring, using the endpoint mean of $T$ for the loss. This gives little weight to nearly dependent orientations, including nearly aligned ones.

The fit restores cubic symmetry despite the preferred order of axes and enlarges the internal symmetry to $O(10)$ in each generation. We neglect phases of the matrix elements, the direct Coulomb energy of the rotor wave function and correlations between generations induced by common gauge modes. The fit thus defines a positive vacuum measure whose accuracy depends on the response assigned to the sea.

\subsection{Vacuum correlations}\label{sec:prrotor-correlations}

We first test whether the sea inhibits rotor motion. In Euclidean time we can read off the rate of replacement directly by counting events. To project toward the vacuum use constant wave functions at both ends of a Euclidean interval of length $\beta=9$. Expanding $e^{-\beta H_X}$ in the replacements $2D_cP_cD_c$ gives a simple sampling measure. Start with independent uniform orientations. At each node an independent Poisson process of rate two replaces the rotor orientation by a fresh uniform one. Multiply this measure by the weight
\begin{equation}
 \exp\left[-\int_0^\beta dt\sum_C V_C(X(t))\right]
 \prod_{(c,t)\ {\rm events}} D_c(X(t^-))D_c(X(t^+)).
 \label{eq:pro-history}
\end{equation}
Between events the pairing field is constant, so the time integral is exact.

To test for trapping we initialized four chains for each of four starts. Three use Poisson events, with uniform, nearly aligned or nearly orthogonal orientations. The fourth uses nearly orthogonal orientations and no events. For alignment add five times a fixed unit vector to each random unit vector and normalize. For near orthogonality instead add eight times one of eight orthogonal unit vectors selected by the three coordinate parities and normalize.

Each sweep visits every node with 25 proposals in succession. With probability $.4$ refresh a uniformly chosen interval with a uniform orientation, adding $1.6$ times the old orientation and normalizing with probability $.2$. Otherwise choose equally between inserting an event at a uniform time and deleting a uniformly chosen event. At a split or merger retain either side with equal probability, drawing a fresh uniform orientation at a split. Multiply the Metropolis ratio from Eq.~\eqref{eq:pro-history} by $2\beta/(N+1)$ for insertion with $N$ events at the node or $N/(2\beta)$ for deletion. Refresh proposals are symmetric.

We kept the last 192 of 264 sweeps, counting events in the central half of the slab and averaging over all pairs of times there spaced by the desired lag on a $.25$ grid. Parentheses give one standard error by jackknife, omitting one chain at a time with the fit fixed. The event rate per rotor is $1.9196(13)$, close to the unperturbed two. The four starting conditions give means between $1.918$ and $1.921$.

We can check the fit and the factorization over cubes by changing the matrix elements in the projected states. We used four nodes per side with the $n=32$ matching. On each history sample three events uniformly from the central half. At each event divide the product of the eight exponentials in Eq.~\eqref{eq:pro-loss} by the fitted amplitude $D_c(X)D_c(\widetilde X)$, using a common gauge draw across cubes. Multiplying each history's rate by its mean ratio changes $1.904(8)$ to $1.902(8)$. At time four, sampling twelve random cubes per history gives a fitted $.270(4)$ per cube against $.0221(4)+.251(5)$ from Eq.~\eqref{eq:pro-cost}. We used 16 chains, recording every second sweep from 50 through 100 with 23 proposals per node.

\lead{Testing alignment without the fit}
Agreement on typical histories could mask a competing ordered vacuum. Indeed, for $F_{ij}=.99$ at all $i\ne j$, $V_C=1.72$ against $.0495(5)$ from Eq.~\eqref{eq:pro-cost}. We therefore test alignment separately with the unfitted matrix elements. For $F=I$ we get $.0793$ against $.0780(10)$. We used 96 independent draws of $(B,\xi)$ and uniform $O(10)$ rotations, summing all 256 sites with the same difference step as in the fit.

Use Eq.~\eqref{eq:pro-cost} directly and replace $D_cP_cD_c$ by the integral operator with kernel $\langle e^{-\sum_{C\ni c}x_C}\rangle_B$. Here $-x_C$ is the exponent in Eq.~\eqref{eq:pro-loss}, with the same $B$ for all eight cubes. We retain the local metric and neglect phases as before.

To look for an instability toward weak alignment before the residual singlet projection, polarize the rotors of generation $A$ in the Coulomb frame with the product wave function
\begin{equation}
 \psi_{\epsilon,q}\propto
 \exp\left[\sqrt{10}\,\epsilon\sum_c
 \operatorname{Re}(\eta^\dagger e^{-iq\cdot m_c}X_c)\right],
 \qquad m_c=(c-2\mathbf e_A)/4 .
\end{equation}
Here $\epsilon$ is small and real, $\eta$ is a unit five-vector and $q\in(2\pi/8)\mathbb Z_8^3$. The curvature of this unprojected product state tests a tendency to order. It gives no direct measurement of the susceptibility of the correlated singlet vacuum. The coefficient of $\epsilon^2$ in the energy per rotor is two for free rotors. A negative coefficient would signal an instability. For a diagonal cost $W$ on $r$ nodes, expanding the normalized expectation and averaging over $\eta$ by color symmetry gives the correction
\begin{equation}
 2\left\langle W\left(\left|\sum_{c=1}^r e^{-iq\cdot m_c}X_c\right|^2-r\right)\right\rangle
\end{equation}
in the uniform measure. The subtraction of $r$ comes from normalizing the state. For $W=2(1-e^{-\sum_{C\ni c}x_C})$ use all 27 nodes around the replacement. Count the central node once, with the mean of its old and new orientations since one enters on each side of the matrix element.

For Eq.~\eqref{eq:pro-cost} draw eight fresh orientations at each primed site with density $\operatorname{tr}(F^{-1})/64$ relative to the uniform law, dividing the integrand by this density. Here $F$ is the unregularized real Gram matrix after transport at $dB$ (sampling rule in Sec.~\ref{sec:prrotor-screen}). Use the orientations before transport in $\psi_{\epsilon,q}$. For the replacement draw 16 independent uniform neighborhoods and new orientations per field. To reduce variance subtract the sum of the eight individual cube losses and add each back with its 19 spectators integrated out. We use four steps per change of a face pole and difference step $.000125$. Errors are over 96 independent field draws for each term.

At $q=0$ the diagonal energy and the loss of overlap both favor alignment, contributing $-.201(26)$ and $-.092(13)$. Together they reduce the free rotor cost by about $15\%$. The estimated coefficients range from $1.707(30)$ at zero momentum to $2.034$ over the $8^3$ momenta. Reverting to the resolution of the fit changes each by less than $.002$ on the same draws. As a check, coupling free rotors by $\mp2 X_c\cdot X_{c'}$ per nearest-neighbor bond gives $2\mp.8\sum_i\cos q_i$. The estimator reproduces the instability at zero or staggered momentum, respectively, using the 20 signed coordinate vectors to integrate the sphere moments exactly.

Strong alignment costs energy even for correlated states. Let $t_c=X_c\cdot n_c$ with $n_c$ any unit vector determined by the other rotors, for instance a neighbor. Since the kernel is at most one and $\int dX_c/(1-t_c)=8/7$, Cauchy--Schwarz with weight $1-t_c$ bounds the replacement expectation by $8(1-\langle t_c\rangle)/7$. Thus for mean alignment $\bar t$ the energy per rotor is at least $(16\bar t-2)/7$. The same samples give $.4136(37)$ for the constant trial state, placing the ground-state upper limit on $\bar t$ at $.3060(16)$ in this positive model. Neither test excludes weak correlated order or a discontinuous transition at smaller alignment.

\lead{Electric response of the hopping terms}
How much does the link dependence of the hopping terms change the tendency to align? Gauge covariance lets us answer this for the longitudinal electric term on a smaller box. At $U=1$ and fixed $X$ let $S$ be the primed block of $\operatorname{sgn} h_A$ and $T(x)=i\phi(x)t$ a gauge generator in the appropriate representation. Rotating both the links and the rotors changes $S$ by $[T,S]$. For the link variation alone we must subtract the change due to $TX$. Separating the changes due to pairing and hopping gives
\begin{align*}
 S_p&=D_Y S[TY-(D_XY)[TX]],\\
 S_h&=[T,S]-D_Y S[TY].
\end{align*}
The other blocks of the flat-link sign are independent of $X$. Since $S$ is the primed block of one minus twice the full occupied projector, the first equality in Eq.~\eqref{eq:pro-metric} gives the additional electric cost $g_0^2\operatorname{Tr}(S_h^2+2S_hS_p)/32$ summed over colors and longitudinal modes. For this comparison we evaluate both derivatives directly on disordered configurations.

On an $8^3$ lattice at $g_0=.01$ the additional cost in the primed block averages about $.05$ per rotor in the constant state. For the coefficient of $\epsilon^2$ at $q=0$ we find $-.0485(146)$ from the longitudinal pairing response alone. Including the hopping derivative changes this by only $(.05\pm.90)\times10^{-4}$. The square and interference contribute $-3.75$ and $+3.80$ in the same units of $10^{-4}$. This cancellation gives no bound on the transverse response.

With unitary Fourier normalization take $|\phi(k)|=1/\omega_k$ for $k\ne0$ with independent uniform phases subject to reality, and $\phi(0)=0$ in momentum space. By color symmetry multiply the result for $t=\operatorname{diag}(1,-1,0,0,0)/2$ by 24. Estimate the trace with one random vector of independent uniform fourth roots of unity. Sample the eight rotors with density $p=.2+.8\operatorname{tr}F^{-1}/64$. Multiply each cost per rotor by $w=2(|\sum_c X_c|^2-8)/p$ to estimate its contribution to the curvature. Since $w$ has zero mean we first subtract a constant from the cost, its average with weights $w^2$ over 16 pilot draws. We quote sampling errors from 496 further draws.

For the sign of $\mathcal A$ and its derivative use an odd polynomial of degree 17. Minimize the maximum error at $e=.45+(b-.45)\sin(\pi j/16000)$ for $0\le j\le8000$ and $b=4.041414$, limiting overshoot above one to the same error at 101 equally spaced points from zero to $.45$. Where $z=0$ replace $b_{\rm L}$ by $-\boldsymbol\sigma\cdot\widehat{\mathbf s}$ and omit the decoupled $\mathrm L'$ singlet pairing there. Add back the difference between the physical and auxiliary signs on the decoupled charged $\mathrm L'$ modes. The fit interval is a numerical choice. We test its adequacy by varying the degree. On 32 matched draws, raising the degree from 17 to 65 changed the hopping correction to the curvature by $(.26\pm.83)\times10^{-4}$, and going from 41 to 65 by $(-.02\pm.07)\times10^{-4}$. We used the sample covariance of the change and the importance-corrected polarization weight, with jackknife errors.

\lead{Search for a light scalar}
A single $X$ carries color. To probe the singlet spectrum we return to the fitted Hamiltonian and contract two generations $A\ne A'$ in the common Coulomb frame. We compare the finite-time logarithmic slope of this singlet correlator with $4$, the cost of exciting two independent rotors, each in a nonconstant harmonic. Let $X_A(p)$ be the unitary Fourier transform on the $8^3$ grid indexed by $m=m_c$, with $p\in(2\pi/8)\mathbb Z^3$. Define
\begin{equation}
 O(p)=X_A(p)^\dagger X_{A'}(p),\qquad
 C_X(p,t)=\langle X_A(p,t)^\dagger X_A(p,0)\rangle .
\end{equation}
The total coarse momentum of $O$ is zero for every $p$. Independence and rotation invariance of the generations give $\langle O\rangle=0$. Each of five colors contributes $C_X/5$ by symmetry, so $C_O(p,t)=\langle O(p,t)O(p,0)^\dagger\rangle=C_X(p,t)^2/5$. We estimate the square by averaging products over all distinct pairs of chains before forming ratios, avoiding a positive noise bias.

The structure factor $C_X(p,0)$ is one for independent uniform rotors and would reach $8^3$ at zero momentum for perfect alignment. Averaging over cubic orbits gives a maximum of $1.047(3)$ at $p=0$. Locally, average the real scalar products of each orientation with its three preceding axial neighbors. The connected autocorrelation of this average falls to $.0205(2)$ of its initial value at $t=1$. For the singlet at $p=0$ and $(\pi,\pi,\pi)$, respectively, we find
\begin{equation}
 \begin{aligned}
 \frac{1}{1.5}\log\frac{C_O(p,.5)}{C_O(p,2)}
   &=3.62(15),\quad 4.08(21),\\
 C_O(p,2.5)/C_O(p,0)&=[8.1(5.5),\ 7.6(4.3)]\times10^{-5}.
 \end{aligned}
 \label{eq:pro-scalar}
\end{equation}
Both slopes are close to the free value. A small contribution at much lower energy would be easiest to see in the tail.

Each state of energy at most $E$ retains at least $e^{-Et}$ of its equal-time strength. Thus for a vacuum correlator with positive spectral weights the fraction through $E$ is at most $e^{Et}C_O(p,t)/C_O(p,0)$. At $p=0$, $C_X(p,2.5)/C_X(p,0)=.0095(30)$. Adding two standard errors to its magnitude before squaring gives $e^{.54\times2.5}(.0095+.0060)^2\simeq.00093$.

To test sensitivity to the sea response we refit at $d=.55$ and $1$, and separately with $\kappa$ increased by half. We obtain estimates below $.0024$ at both momenta (last 99 of 132 sweeps in 16 chains each). Doubling the discarded sweeps raises the largest estimate to about $.0027$. This suggests little low-energy strength in these channels, assuming sufficient vacuum projection. The sampling errors test neither this assumption nor the reduction of Eq.~\eqref{eq:pr-H}.

\subsection{A probe of a single rotor}\label{sec:prrotor-screen}

The preceding singlet excites two rotors at flat links. We can probe a much lower energy by screening the color of a single rotor with the uniform gauge field. For the generation with $xyz$ transport use the adjoint harmonic $Q_c$ and vector source
\begin{equation}
 Q_c=\sqrt{5/4}\,(X_c X_c^\dagger-I/5),\qquad
 \mathcal O_i=\sum_c(-1)^{m_z}\operatorname{tr}(Q_c Z_i),
 \label{eq:pro-adjoint}
\end{equation}
where $s Z_i$ is the uniform part of the link angle matrix and $s=g_0^{2/3}/n$. Alternating the sign along $z$ selects momentum $\pi/4$ in lattice units. The screening cost is small. The double commutator of $Z_i$ with the uniform-field Hamiltonian gives a mean energy $36s/\langle |Z|^2\rangle<.004$, where $|Z|^2$ sums the squares of all 72 real components (Sec.~\ref{sec:prwave-soft}).

A rotor can move while a virtual fermion pair is present. To include this motion we set aside the fit and estimate the leading electric correction about the flat-link vacuum of Eq.~\eqref{eq:pr-H}. Replace the coefficient two of $1-K_c$ in Eq.~\eqref{eq:pr-H} by $\rho$. Every nonconstant harmonic then costs $\rho$ at flat links. We retain the response of $Y$ about independent uniform rotors. For each real orthonormal link mode $\nu$, including color, let $u_{y\nu}=\partial_\nu Y_y(0)$ at fixed $X$. For a representative cube $C$ set $\sigma=\sum_{c\in C}(-1)^{m_z}Q_c$. With on-site metric four the instantaneous electric shift relative to the vacuum is
\begin{equation}
 \delta_{\rm inst}=2g_0^2\sum_{y\in C,\,\nu}
 \left\langle(\operatorname{tr}\sigma^2-8)|u_{y\nu}|^2\right\rangle .
\end{equation}
Indeed the color contraction weights the average by $\operatorname{tr}\sigma^2$, with mean eight since $\operatorname{tr}Q_c^2=1$. Rotors outside the cube cancel against the vacuum. The number of cubes cancels the volume in the source normalization.

In the frame following the sea one derivative in the electric energy can act on the vacuum and the other on the gauge wave function. For a transverse mode of frequency $\omega>0$ this cross term creates a pair and one gauge quantum with amplitude $g_0\sqrt{\omega/2}$ times the vacuum derivative. The energy denominator is $b-\rho\sum_{c\in C}K_c$ with $b=2\Lambda+\omega+8\rho$ in the vacuum, reduced by $\rho$ for the excited rotor. Expand its inverse in the replacements. After $j$ independent uniform replacements at uniformly chosen corners let $\sigma_j,u_j$ be the new values of $\sigma,u_{y\nu}$ and $R_j$ the accumulated rotation. For each $y$ and each such mode subtract from $\delta_{\rm inst}$
\begin{equation}
 2g_0^2\sum_{j=0}^{\infty}\omega(8\rho)^j
 \left\langle (u_j\cdot R_j u_0)
 \left[\frac{\operatorname{tr}(\sigma_j\sigma_0)}{(b-\rho)^{j+1}}
       -\frac{8}{b^{j+1}}\right]\right\rangle .
 \label{eq:pro-resolvent}
\end{equation}
The two terms in brackets come from the excited state and vacuum, respectively. Sample $y$ uniformly, a frequency with probability proportional to its momentum multiplicity, and $j$ geometrically with successive probability ratio $8\rho/(b-\rho)<1$. Divide by the sampling probabilities and sum all transverse modes at that frequency. For the instantaneous term sum over all modes at the same $y$ with weight 256. Use four rotation steps per change of a face pole.

To sample large derivatives, bias the initial uniform distribution by $\operatorname{tr}(F^{-1})/64$. Each diagonal entry of $F^{-1}$ is the reciprocal of the squared length perpendicular to the other seven orientations. Thus at one random corner change the law of this squared length from $\operatorname{Beta}(3/2,7/2)$ to $\operatorname{Beta}(1/2,7/2)$, keeping both component directions uniform. Average the instantaneous term over both ends and divide both contributions by the mean bias density at the ends, using reversal symmetry. With on-site pairing we find shifts $-.326(4)$ at $\rho=2$ and $-.257(7)$ at $\rho=.45$ (standard errors over $100$ and $32$ independent blocks of $8192$ histories).

To include hopping replace $|u_{y\nu}|^2$ in the instantaneous shift by $\sum_{y'}M_{y-y'}u_{y\nu}\cdot u_{y'\nu}$ with $M_r=(4n^3)^{-1}\sum_q e^{iq\cdot r}M(q)$. Use real scalar products and include both cubes' distinct corners in $\sigma$, replacing eight by their number. Sample $y$ uniformly and separate coincident, nearest and all other pairs, using 32 blocks of $16384$, $4096$ and $4096$ draws, respectively. Within each group sample displacements in proportion to $|M_r|$, retaining the sign and total absolute weight. Bias one randomly chosen cube as above and divide by the mean bias density of the two cubes. Since the vacuum-subtracted color factor has zero uniform mean, we reduce variance by centering the derivative product before dividing by this density (using 4096 independent pilot draws per group). The instantaneous shift changes from $-.194(7)$ without hopping to $-.059(2)$.

For the frequency-dependent correction we approximate the effect of hopping by a factor $1/3$. Thus at $\rho=2$ the net shift is about $-.059+(-.326+.194)/3$. With this assumption and the screening cost, we estimate characteristic energies near $1.90$ at $\rho=2$ and $.37$ at $\rho=.45$. Varying the factor over the range of $M(q)$ moves either estimate by at most $.011$. This variation tests only the scale of the correction. Hopping can also change propagation during the virtual excitation. Thus with the same source we expect a signal inside the window for the slower rotor and well above it at the chosen rate. Mixing with ordinary multiparticle states could broaden the signal, especially at the higher rate.

There is a further uncertainty in both estimates. Nearly dependent corners can carry a large electric cost through the derivatives of the interpolated field. Biasing the draws as above lets us estimate their contribution in the uniform measure. The interacting vacuum may suppress these configurations, particularly at the slower reset rate. The effect on the excitation energy depends on the difference of two shifts after the excited state and vacuum readjust. Varying the hopping factor does not test this effect.

\subsection{Bosonic degrees of freedom}\label{sec:prrotor-weights}

The cost of representing the vacuum depends also on the angular resolution required for the gauge links and rotors. For links we can estimate the scale of electric quantum numbers by assigning half of the free transverse zero-point energy to the electric field. With two polarizations per color the mean quadratic Casimir $C_2$ per link satisfies
\begin{equation}
 g_0\sqrt{\langle C_2\rangle}
 =\left[\frac{24}{3n^3}\sum_{k\ne0}\omega_k\right]^{1/2}
 \simeq4.37 .
\end{equation}
Thus even at weak coupling a basis of link representations must accommodate large electric quantum numbers.

For the rotors the choice of basis matters. In the frame following the paired sea the weight of the constant harmonic is $\langle P_c\rangle$. Since the vacuum amplitude of Eq.~\eqref{eq:pro-model} can be chosen positive and $0<D_c\le1$ pointwise, $\langle P_c\rangle\ge\langle D_cP_cD_c\rangle$. Counting an event at $c$ inserts $2D_cP_cD_c$ in the Euclidean evolution. Half the measured rate therefore gives a lower estimate of $.9598(7)$ per rotor, assuming vacuum projection.

In the original variables changing $X_c$ also rotates the sea. To illustrate the effect, approximate its overlap at fixed links by the product of $[(1+Y\cdot Y')/2]^3$ over primed sites, reducing the on-site exponent eight to allow for hopping. Retain the 32 sites with $\|y-c\|_\infty\le3/4$. In the interpolation of Sec.~\ref{sec:practical-pairing} four have vertex weight $w_v=7/8$ and 28 have $w_v=5/8$. All other poles entering each average make nonobtuse angles with that vertex. Thus $Y$ lies within $\arctan[(1-w_v)/w_v]$ of the transported vertex. For two values of $X_c$ separated by angle $t$ each factor is at most
$\cos^6(\max\{0,t-2\arctan[(1-w_v)/w_v]\}/2)$.
Integrating the product of these bounds against the normalized measure proportional to $\sin^8t\,dt$ on $[0,\pi]$ gives $.0292$ rounded up. This bounds every row integral of the symmetric overlap kernel and hence, by Cauchy--Schwarz, the constant harmonic weight for \emph{any} rotor amplitude in this overlap model. Thus a broad distribution of angular momenta of the bare rotor can occur even in the entangled vacuum. Excitations of the Hamiltonian that carries the sea along with the rotor are counted by harmonics of the vacuum coefficient (Sec.~\ref{sec:continuum-rotor}). These estimates favor treating the sea and rotors together. They give no bound on the truncation error for the full lattice.

\SupplementSection{Spectroscopy of the mirror fermions}{sec:prmirror}

Even with disordered rotors and a large fermion gap at each fixed configuration of the pairing field, a mirror excitation could cost little energy. For example, an extra fermion can prevent the filled sea from making a pair as the links fluctuate. This can reduce the energy relative to the vacuum.

We first ask where the spectral weight of a visible unpaired line goes when pairing is restored. On a $128^3$ lattice the unpaired mirror and light spectator fall below $.54/a$ at trivial holonomy. At the same momenta we include the vacuum phase in a single periodically repeated cell and compare with a light pair. We also test the original source on $32^3$. Finally we search for localized states that could have little overlap with the original plane wave, allowing arbitrary one-fermion wave functions in a valence approximation. Throughout we take $g_0=.01$, measuring Euclidean time in units of $a$ and energy in units of $1/a$.

\subsection{A charged mirror and a light spectator}\label{sec:prmirror-charged}

To probe a complex representation with a gauge singlet we add a mirror and remove a light fermion in the same representation, using different generations to avoid a vacuum contraction. Choose $q=(1,1,1)\pi/n$ on the lowest antiperiodic shell and take
\begin{equation}
 \mathcal O_q=\frac1{\sqrt5}\sum_{i=1}^5
     \mathrm R_{\!1,i,+}^{\prime\dagger}(q)\,\mathrm L_{2,i,+}(q) .
 \label{eq:pm-source}
\end{equation}
Here $i$ labels the $\overline{\mathbf5}$ and $+$ selects the eigenvector of $\boldsymbol\sigma\cdot\hat q$ with eigenvalue one. Use normalized plane waves on the two lattices, including the primed offsets~\eqref{eq:pr-grid}. The hole carries momentum $-q$. At each insertion we transform the spatial links and both fields to a common Coulomb gauge. For example, maximize the sum of the real parts of the link traces on the orbit and select one maximum up to a constant rotation, which drops out of the contraction. Set the source to zero on exceptional orbits with ambiguous frame. We work perturbatively near identity links.

A light excitation gives a slowly decaying contribution to the Euclidean correlator $C(t)$. In the ground state $|\Omega\rangle$ of energy $E_\Omega$, let $W(w)$ be the squared norm of $\mathcal O_q|\Omega\rangle$ projected onto excitation energies through $w/a$. Then
\begin{equation}
 C(t)=\langle\Omega|\mathcal O_q^\dagger e^{-ta(H-E_\Omega)}
          \mathcal O_q|\Omega\rangle,\qquad W(w)\le e^{tw} C(t).
 \label{eq:pm-positive}
\end{equation}
Each such state retains at least $e^{-tw}$ of its initial contribution. We keep the absolute normalization~\eqref{eq:pm-source} so that a loss of overlap on pairing is part of the signal.

\lead{Calibrating the source}
To see the effect of pairing we need a box in which the unpaired line lies well below $.54$. Switch off the $\mathrm R'$ pairing and the accompanying rotations, retaining the kinetic energy. At identity links the mixing $z$ vanishes at $q$ and the Wilson symbol~\eqref{eq:pr-wilson} reduces to $\exp(i\boldsymbol\sigma\cdot\hat q\,\pi/n)$. Thus $b_{\rm R}$ in Eq.~\eqref{eq:pr-raw} has positive eigenvalue $\tan[\pi/(2n)]$. The source fills an empty mode and removes an occupied one, giving a line of unit strength at
\begin{equation}
 w_{\rm off}=\varepsilon(|q|)+\Lambda S_\gamma\big(\tan[\pi/(2n)]\big).
 \label{eq:pm-off}
\end{equation}
By Eq.~\eqref{eq:pr-light}, $w_{\rm off}=1.705$ on side 32. Here even an unpaired mirror would escape detection in our window. Enlarging the box to side 128 at fixed spacing and trivial holonomy gives $w_{\rm off}=.25718$, including $.04250$ for the spectator, and $C(2)=.59789$. This calibration relies on the choice of holonomy. A flat uniform connection can shift the momentum of each color, moving its line above the window or even reversing the helicity selected by our fixed spinor. A light control is also available with pairing on. Replacing $\mathrm R'$ by a negative helicity $\mathrm L$ of generation three gives a line at $2\varepsilon(|q|)=.08501$ to leading order.

The steep slope of $S_\gamma$ enhances radiation from the unpaired mode. To check whether this could obscure the line on side 128 we estimate its second moment about $w_{\rm off}$. Since $[aH,\mathcal O_q]=w_{\rm off}\mathcal O_q$ at zeroth order, we need the squared norm of the one-gluon part of the commutator acting on the free vacuum.

For a link wave of momentum $k$, differentiate each gauged symbol in Eq.~\eqref{eq:pr-h} before assembling the vertex. In a coordinate block $j$ the sum over insertion points gives the change of the symbol on adding $k_j\mathbf e_j$, divided by $e^{ik_j}-1$, apart from the common vertex factor. Take the limit when $k_j=0$. Average over the six orders in which the components are added. For the sign term multiply the matrix element of $\delta\mathcal A$ between eigenstates of eigenvalues $u,v$ by $[S_\gamma(u)-S_\gamma(v)]/(u-v)$, using the derivative at coincidence. For the added particle sum over positive outgoing energies and for the hole over negative ones, by Pauli exclusion. Sum the squared amplitudes over both transverse polarizations with color and oscillator factor $g_0^2(12/5)/(2n^3\omega_k)$, $\omega_k^2=4\sum_j\sin^2(k_j/2)$. Group nonzero gluon momenta by largest absolute momentum index with successive upper limits $2,4,8,16,32,64$. In each shell sample up to 1024 momenta uniformly without replacement and multiply the mean by the shell size. The hole and particle contribute $3.86$ and $7.79$ in units of $10^{-5}$, giving a root mean square width $.0108$, small compared with $.54-w_{\rm off}$. We neglect binding and motion of the spatial zero mode.

\lead{Fluctuating fields}
We approximate the Coulomb-frame singlet correlator by propagation on prescribed temporal-gauge paths. With pairing on, small changes in the links can appreciably change $Y$, particularly when the transported corners are nearly dependent. To retain this effect we let the links fluctuate in $Y$ while setting them to one in the fermion hops. We use a free spectator, omit rotations of the external fermions between Coulomb and temporal gauges and again fix the spatial zero mode.

In this section $h$ denotes the time step and $d$ the side of a spatial patch. We hold the spatial links fixed on successive intervals of length $h$ from time zero to four, inserting the source at one and removing it at three. For each of the 24 colors draw a real Gaussian transverse potential. In momentum space $A_i(-k,t)=\overline{A_i(k,t)}$. For each nonzero periodic momentum the covariance $\langle A_i(k,t)\overline{A_j(k,t^{\prime})}\rangle$ is
\begin{equation}
 \left(\delta_{ij}-\frac{d_i\bar d_j}{\omega_k^2}\right)
 \frac{e^{-\omega_k|t-t'|}}{2\omega_k},\qquad d_j=e^{ik_j}-1 ,
 \label{eq:pm-maxwell}
\end{equation}
using unitary Fourier normalization. Add the forward gradient of an independent scalar with increments of variance $h/\omega_k^2$, independent between steps, setting the scalar to zero on the interval just before the midpoint. Exponentiate the sum with coupling $g_0$. To draw only the fields near the propagating mirror, Fourier transform the covariance on the full torus and factor the submatrix on the region of interest. This retains even the longest wavelengths.

Even with the rotors fixed, a change of links can rotate the interpolated pairing field and reduce the overlap of the two seas. We approximate this suppression by a real weight on the first-generation rotors at given links. At fixed $X$ let $\delta p_{ij}$ be the change across a time cut in the pole of the eight corners of a rotor cube, transported in order $xyz$ to $(i,j,2)$ relative to its lower corner, $i,j=1,2,3$. Use the weight
\begin{equation}
 \exp\left[-.75\sum_{\rm cuts,\ cubes}\sum_{i,j} b_{ij}
                |\delta p_{ij}|^2\right],\qquad
 b=\frac14\begin{pmatrix}9&11&9\\11&21&11\\9&11&9\end{pmatrix}.
 \label{eq:pm-pressure}
\end{equation}
These nine poles sample the most sensitive part of the interpolation. At fixed $i,j$ moving the endpoint in $z$ adds the same transport to all corners. The coefficients approximate the relative contributions of the different columns to the loss of overlap. Below we check how the return changes with a different treatment of the local vacuum overlap. We neglect the vacuum phase and feedback on the gauge distribution.

Keep three rotor cells per side and close the rotor couplings periodically on this region. Before weighting, each rotor starts uniformly on $S^9$ and is replaced at Poisson rate two. Thus at successive interior cuts it copies its previous orientation with probability $e^{-2h}$, otherwise drawing a fresh one. In each of 16 sweeps visit every rotor, choosing at random to scan its cuts forward or backward. Redraw each copy decision and fresh orientation from the free law, propagating the change up to the next refresh and accepting with the Metropolis ratio from Eq.~\eqref{eq:pm-pressure}. Use free ends. We alternate free, nearly aligned and nearly orthogonal starts. For alignment add eight times a fixed unit vector to each standard Gaussian ten-vector before normalization. For the static nearly orthogonal start use the same Gaussian prescription with the bias axis chosen from eight orthogonal axes by the three coordinate parities. Keep each initial orientation fixed across Euclidean time.

Finally draw Poisson counts conditioned on the recorded copies (zero events) or refreshes (at least one), unconditioned on the two end intervals. Randomly order the events within each interval with independent uniform intermediate orientations.

\lead{Propagation of the pair}
We first compute the mirror propagator with on-site pairing alone. At zero momentum and uniform $Y$, rotating the hole spin by $J=i\sigma_2$ gives two identical spin copies of
\begin{equation}
 B(Y)=\begin{pmatrix}0&\mathcal N(Y)\\\mathcal N(Y)^\dagger&0\end{pmatrix},
 \qquad B(Y)^2=1 .
 \label{eq:pm-clifford}
\end{equation}
Use this matrix at the actual orientation $Y$ at each primed site. The one-body transfer at fixed $Y$ for time $\delta t$ is $\exp[-\Lambda\delta t B(Y)]$. For successive orientations $Y,Z$ the Clifford product $B(\widehat{Y+Z})B(Y)$ rotates the two bands at $Y$ to those at $Z$. To follow a rotor replacement use four such rotations. The orientation changes only in the first four and last four intervals of length $1/16$ of the interpolation in Sec.~\ref{sec:practical-pairing}. Sample the end of every second moving interval. Since these rotations intertwine the transfers, only the order of replacements within a step matters. At a change of links the wave function is continuous, so the two bands mix. A pair made at one cut can survive to the next.

The Wick contraction at fixed fields includes this effect. Let $T(t,s)$ be the product of these transfers from $s$ to $t$, inverted for backward evolution. To impose vacuum boundary conditions take orthonormal bases $u_-(0),u_+(4)$ for the negative and positive bands at the respective ends. At insertion form
\begin{equation}
 F_-=T(1,0)u_-(0),\qquad F_+=T(1,4)u_+(4),\qquad
 Q=(F_+,0)(F_+,F_-)^{-1}.
 \label{eq:pm-wick}
\end{equation}
The unit jump of the Green function at the source splits into a wave going to the future in the span of $F_+$ and one going to the past in the span of $F_-$. Thus $Q$ projects onto the first space along the second. The forward contraction for a particle column $e_i$ of color $i$ is $e_i^\dagger T(3,1)Qe_i$. It is already divided by the vacuum amplitude whose effect we approximated in sampling the fields. Multiply by $e^{-2\varepsilon(|q|)}$ for the hole and take the real part. The spatial phases cancel. By translation through rotor cells we can estimate the volume mean by averaging all $4^3\times4$ primed sites in the central cell, with one uniformly sampled color per history.

To estimate how much hopping changes the signal, compute the return with and without hopping on the \emph{same} patch. Add the mean difference to the local result for the entire cell. Choose a random octant of the cell ($2^3\times4$ primed sites), repeat its $Y$ periodically and impose the Bloch phase $e^{idq_j}$ along axis $j$ for patch side $d=2$. Use the full block of $\mathcal A$ sensitive to pairing, including $\mathrm L'$ at $r\ge4$. Approximate the two band projectors by $P^\pm=(1\pm p_{37}(\mathcal A))/2$, fitting the odd polynomial of degree 37 to one by least squares on 1025 equally spaced points from $.36$ to $3.25$. For successive orientations let $P_1,P_2$ denote these projectors for the same band. Our approximation to the polar rotation is
\[
 v\ \longmapsto\ (1+D/2+3D^2/8)P_2v,\qquad D=1-P_2P_1 .
\]
For exact projectors and $v$ in the incoming band this expands $(P_2P_1P_2)^{-1/2}P_2v$ on the new band through second order in $D$.

To implement the jump~\eqref{eq:pm-wick} on the patch, let $p,m$ arrive at a cut from earlier and later times and $a_+,b_-$ leave toward later and earlier times. Let $v$ now denote the normalized $\mathrm R'$ plane wave on the patch for the chosen color and helicity, zero except at insertion. With $P_1^\pm,P_2^\pm$ the earlier and later band projectors, resolving $a_++m-p-b_-=v$ gives the iteration
\begin{equation}
 a_+=P_2^+(p+v)+(P_2^+-P_1^+)b_- ,\qquad
 b_-=P_1^-(m-v)+(P_1^--P_2^-)a_+ .
 \label{eq:pm-iteration}
\end{equation}
Between cuts we assign the paired bands energies $\pm\Lambda$ and propagate in either direction by the rotations above and $e^{-h\Lambda}$. We ask how much the motion of the paired vacuum can enhance the return despite this energy cost. Start with zero incoming waves at the ends and $b_-=0$ everywhere. Sweep forward for $a_+$, backward for $b_-$ and forward again. Take the real overlap of $a_++m$ at the detector with the inserted wave, including the same hole factor as above. The flat-link bound of Sec.~\ref{sec:practical-flat} does not cover the link-dependent orientations on these periodically repeated patches. In particular the eigenvalues need not lie in the fit interval. Both the polynomial and the short iteration can alter a small return.

To check the interval we estimated the extreme eigenvalues of $|\mathcal A|$ just after the cuts at times $1,2,3$ on the $d=2$ patch of one $n=128$, $h=.25$ history in the band measurement below. We used 720 Lanczos steps on $\mathcal A^2$ from a complex Gaussian vector in the pairing-sensitive block. The low estimates were near $.345$ and the high ones between $2.91$ and $2.99$. Thus we already see modes below the fit interval, where for example $p_{37}(.345)\simeq.971$. We check norm loss separately on side 32.

\lead{Size of the signal}
The finite slab and approximate propagation need not preserve spectral positivity. We therefore use Eq.~\eqref{eq:pm-positive} as a diagnostic. For a positive spectral measure, a line below $.54$ carrying a tenth of the unpaired strength contributes at least $.1e^{-1.08}\simeq .034$ to $C(2)$. On 192 independent histories per step size we find local returns $.00581(18)$ at $h=.5$ and $.00597(17)$ at $h=.25$. The hopping correction on 16 additional histories at the finer step is $.00000(55)$. Adding the finer-step means and combining their independent sampling errors in quadrature gives
\begin{equation}
 C_{\rm on}(2)\simeq .00597(57),\qquad C_{\rm off}(2)\simeq .598 .
 \label{eq:pm-contrast}
\end{equation}
This hundredfold decrease is evidence against a prominent light line in this channel.

\lead{Where the strength goes}
To locate the missing strength on the same lattice we combine measurements at three times. For singlet energy $w$ including the hole, put $x=e^{-w/2}$ and let $\ell(x)$ join the points on $x^4$ at $w=1,4$. The chord lies above the curve between the endpoints and its extension lies below the curve outside them. Normalizing the largest difference to one gives
\[
 F(x)=\frac{\ell(x)-x^4}{\max_{y\ge0}[\ell(y)-y^4]}
 \ \le\ {\bf1}_{[1,4]}(w).
\]
Thus integrating $F$ against a positive spectrum gives a lower bound on the strength in this band. Replace $x^j$ by $C(j/2)$ in the polynomial to obtain the integral $I$. On 48 independent histories at each step we keep the insertion at one, varying the detector time and including the $d=2$ correction on each history. We jackknife the moments together.
\[
\begin{array}{cccccc}
 h&C(0)&C(1/2)&C(2)&I&\substack{\text{Lower estimate as a}\\\text{fraction of } C(0)}\\ \hline
 .50&.50656&.16327&.00680&.404(20)&80(4)\%\\
 .25&.50665&.16120&.00549&.418(23)&82(5)\%
\end{array}
\]
Under the positivity assumption, these lower estimates account for about $.4$ of the unpaired unit residue, or about four fifths of the surviving paired strength.

At $h=.25$ with two or four rotor cells per side we obtained local returns $.00591(22)$ and $.00570(19)$ on 128 histories each. At $h=.5$ we sampled all $32^3$ rotors of this family on $128^3$. With free and aligned starts we took 10 and 6 sweeps, respectively. Averaging over 128 and 96 random cells gave $.00564$ and $.00539$. On the latter history we compared the lower octant with the entire cell for two cells with the largest single-cut costs and two controls. The hopping correction changed by as much as $.0047$, comparable to the residual signal.

To hold the averaging region fixed we divided a cube of side eight into patches of side $2,4,8$ in turn. On four histories at $h=.25$ the first forward sweep alone gave mean hopping returns $C(2)=.00631,.00607,.00597$ over the same 2048 sites. Restoring the wave norm after the rotations in each interval, leaving the projections at link changes untouched, shifted these spatial averages by at most $.00021$ on any history. This tests numerical damping during rotations alone. Applying the same filter $F$ to these forward sweeps gives $77(6)\%$ of the contact strength for $d=2$ and $76(6)\%$ for $d=8$.

\lead{Sensitivity to the sea}
We can let the same local fermions determine both the propagator and the relative weight of a history. Start the rotors uniformly with free Poisson replacements, omitting Eq.~\eqref{eq:pm-pressure}. At each primed site $y$ propagate the initial occupied band across a slab of length eight at $h=.5$ and project onto the final occupied band. Write $B_y^-$ for this matrix in orthonormal bases including both spins, removing the growth $e^{8\Lambda}$ from each column. Nambu doubling gives a square root in the relative vacuum amplitude. For a cluster of cells use the weight
\[
 \left(\prod_{y\ {\rm in\ region}}|\det B_y^-|^{1/2}\right)^\nu .
\]
We compare the local cost $\nu=1$ with $\nu=.30$, allowing for the reduction by hopping suggested by Eq.~\eqref{eq:pro-metric}. Measure the local return at separation two centered on the slab. Use all 256 primed sites per cell in the determinant. To estimate the return in each cell sample one color and every sixteenth primed site in lexicographic order, with random offset. Average over cells, then divide the mean weighted return by the mean weight.

For one cell on 512 histories and a $2^3$ cluster on 128 histories, the shifts from the corresponding unweighted means at $\nu=.30$ were $+.00013(7)$ and $+.00039(26)$. We propagate errors to first order, retaining correlations with the unweighted means. The effective sample sizes (squared sums of weights divided by sums of squares) were 399 and 19, falling to 185 and 4 at $\nu=1$. The local shifts are small on the scale of the lost signal. The rapid loss of statistics prevents extrapolation to the whole lattice.

\lead{Keeping the vacuum phase}
To test the phase omitted from the large box we restore the link dependence of the hops and propagate the filled sea and both constituents together. We treat one generation at Bloch momenta $\pm q$ of side 128 by repeating a single physical cell. Use the four primed sites attached at $(1,1,1)$ in a rotor cube and repeat the three links there in the hops. Draw transverse fields from Eq.~\eqref{eq:pm-maxwell} and eight free corner rotors. The hole now belongs to the same generation in both the mirror and light tests. For the light pair we replace the mirror creation operator in Eq.~\eqref{eq:pm-source} by $\mathrm L^\dagger$ of negative helicity.

At $h=.5$ split each wait equally around the ordered replacements. For successive smooth signs $S_1,S_2$ use the unitary polar factor of $1+([S_2,S_1]-(S_2-S_1)^2)/4$ once per complete replacement, retaining the phase of Eq.~\eqref{eq:pr-reset}. Treat $-q$ modes as holes. Use the same boundary prescription at both ends, with and without pairing. Fill the lowest 316 levels in this basis and fix the phase by positive overlap with the unpaired sea at identity links. This overlap can vanish, for instance when the light sector decouples and its occupation changes. If there is no gap at the filling or the least singular value of the occupied overlap matrix is below $10^{-9}$, use the reference sea itself. We retain the history in either case. In our sample the least singular value exceeded $.70$ at every boundary and we never needed the fallback.

Prepare for one time unit before insertion. Draw the two halves independently given common midpoint fields, since reflection of a single history would cancel its phase. Use the two intervals nearest the midpoint on either side for contact, and all four on either side for time two.

For occupied columns $U,V$ propagated to the middle use $\det(U^\dagger V)$ with the scalar factors of the centered Hamiltonian and the resets. For a polar step $R$ the centered lift contributes $e^{-i\arg\det R/2}$ in addition to the phase in Eq.~\eqref{eq:pr-reset}. To create in wave $u$ and annihilate in $v$, vary the occupied columns $W$ at insertion by $uv^\dagger W$. Differentiating once on each side includes disconnected contractions. Subtract the corresponding uniform-field vacuum energy at identity links in every propagation, including each control below.

To integrate Eq.~\eqref{eq:pr-curv} we sample the strip for moves directed out from the midpoint. Reversal changes the sign of the flux, so the inward ket factor is $e^{i\theta}$ for total outward flux $\theta$ averaged over references and orderings. Both Bloch partners enter the trace. For the replaced corner $i$ the triangle is always present. Each square involving a second corner $j$ occurs with probability $1/2$. When sampling a face draw independent uniform reference orientations and a uniform order of the eight corners, conditioned for a square on $i$ preceding $j$. For the triangle use the values at the other corners just before replacing $i$ on the reference path. For a square start just before replacing $j$ there, sweeping $j$ in the first coordinate and moving $i$ in the second.

Only certain parts of these faces have nonzero curvature. At corner $i$ let $b_i$ count the distinct dimensions $r$ of spatial faces containing it that enter the interpolation at any of the four primed sites. An interpolation weight affects the pole average only as it crosses one of the corresponding intervals $((3-r)/16,(4-r)/16)$. On a triangle two weights must be in these intervals, with three choices of the large weight. On a square either weight at each corner can be the small one. The areas including order probabilities are therefore $3b_i^2/256$ and $2b_i b_j/256$, respectively. Select a move and face in proportion to these areas and a point uniformly in its active region. With the face orientation of Sec.~\ref{sec:practical-motion}, the curvature there times the sum of areas estimates $\theta$. To reduce variance generate eight such candidates and evaluate the trace on one with probability $p$ proportional to $10^{-12}+\|ab^T-ba^T\|_F$, where $a,b$ are the two derivatives of the four real ten-vectors stacked together. Divide by $8p$.

Estimate the phase separately on the first unit of each half counted from the midpoint and on each additional interval, multiplying the factors and conjugating the bra. The sum of active areas $A$ grows with the number of moves. To control fluctuations on long histories we increase the sampling effort with $A$. On each segment draw $N$ from a Poisson law of mean $\lambda=1+(A/8)^2$ and independently generate $\max(8,N)$ angle estimates $\theta_j$ as above. Use the factor
\[
 1+\frac i8\sum_{j=1}^8\theta_j
 +\left[\prod_{j=1}^N(1+i\theta_j/\lambda)
 -1-\frac i\lambda\sum_{j=1}^N\theta_j\right],
\]
taking it to be one for $A=0$. At fixed history the product has mean $e^{i\theta}$ and second moment of its modulus $\exp(\mathbb E\theta_j^2/\lambda)$ by the Poisson generating function. The two linear estimates have the same mean. The bounded move derivatives of Sec.~\ref{sec:practical-pairing}, smooth sign and positive floor in the sampling weights give $|\theta_j|\le C A$ with $C$ independent of the history. Thus the product has bounded second moment even for arbitrarily many moves. The linear terms grow at most polynomially in mean square with the move count, which itself has a Poisson law. At fixed cell size and duration the unnormalized matrix elements are bounded, since the rotations are unitary and the fermion Hamiltonians have uniformly bounded norm.

We used 17 independent midpoint samples with pairing. For the mirror the direct estimate at time two was $.0108(26)$ after division by the vacuum return and normalization to one at contact. To reduce the error we form a control for each \emph{unnormalized} amplitude (vacuum, mirror pair and light pair) as follows. Propagate independent light and massive blocks with the same links, using $-\boldsymbol\sigma\cdot k$ times the Taylor polynomial of $\varepsilon(|k|)/|k|$ through $|k|^{10}$ and Eq.~\eqref{eq:pr-mass}, respectively, with the six hopping orders of Sec.~\ref{sec:practical-assembly}. Use their complex vacuum factors and the light block for the spectator and light pair. In both samples we set the control to zero if any momentum triple leaves $|k|<.5$ or a block fails the boundary overlap test. We use this restriction only in the control.

For the mirror part of this control use Eq.~\eqref{eq:pm-clifford} separately at each of the four sites and also at their normalized mean orientation. Rotate directly between endpoints of each replacement, omitting the scalar phase. Write $\ell_j$ for the log modulus of the on-site vacuum amplitude at site $j=1,\ldots,4$, $\bar\ell$ for their mean and $\ell_0$ for the log modulus at the mean orientation. Multiply the other vacuum factors by
\[
 \exp\!\left[\min\{0,\,4.399747\ell_0+
       3.289048(\bar\ell-\ell_0)\}\right].
\]
For the mirror pair multiply the vacuum-divided on-site particle line at the mean orientation by $1.012272$ and contract with the light hole as in Eq.~\eqref{eq:pm-source}. The first two constants calibrate the response to common and relative changes of the four orientations about uniform field at identity links. The third matches the contact strength there. The net coefficient of $\ell_0$ exceeds one, so the weighted line vanishes by continuity at zero on-site vacuum amplitude.

Subtract the control on the same 17 histories and add its mean on 384 independent ones. With pairing off evaluate all 401 histories, using the same fields. For each jackknife deletion omit a midpoint and all its matched measurements, recompute the ratios and add the two groups' jackknife variances.

Divide each mean amplitude by the corresponding mean vacuum amplitude and normalize the return to one at contact. At time two we find
\[
\begin{array}{lcc}
 &\text{Pairing off}&\text{Pairing on}\\ \hline
 \text{Mirror and hole}&.58041(12)&.01158(52)\\
 \text{Light pair}&.84458(17)&.84447(17)
\end{array}
\]
The off-to-on ratio of contact-normalized mirror returns is $50.1\pm2.3$. The hundredfold change in Eq.~\eqref{eq:pm-contrast} includes the loss of contact strength in the large-volume calculation. For the light pair the difference, off minus on, is $.000109(52)$. For the repeated links in this sample every momentum triple entering the six hopping orders satisfies $|k|<.5$. Thus $\mathrm C=-\mathrm L$ by Eq.~\eqref{eq:pr-rotation} and the light fermions propagate independently of the pairing field on each history. The difference tests the change in vacuum weights. Spatially varying links can also mix the branches.

Using the first eight and the remaining nine paired midpoints separately gives ratios of $49.93$ and $50.31$. The difference is $.38\pm.88$ accounting for the common control sample, which supplies about $96\%$ of the variance of the combined ratio. Replacing the complex vacuum weight by its modulus leaves the table unchanged at this precision. The sampling errors do not test the restriction to one cell and two momenta or the sensitivity to rare histories.

Take transverse fields at interval centers, leaving a gauge half-step at each end. The Poisson average of the rotations is the exponential of a Hermitian operator, so the symmetric transfer is positive. Normalize the two prepared states to unit norm at contact. Before division by the vacuum return, the light return is at most $e^{-2E_0}$ for ground energy $E_0$. Each unit of mirror strength through $E_0+.54$ contributes at least $e^{-2(E_0+.54)}$. The common vacuum factor cancels in the ratio. Thus the fraction of prepared mirror strength in this window is at most $e^{1.08}$ times the mirror return divided by the light return. With pairing we estimate this upper limit as $.0404(18)$. This check avoids polynomial propagation. Repeating a cell enhances uniform fluctuations and forces any rare configuration to recur in every neighboring cell. This leaves the abundance of such configurations and the phase of the vacuum in the full volume uncertain.

\lead{The strength of the singlet on the smaller lattice}
At $n=32$ the unpaired line already lies above our window. We can still measure how much strength remains and where it lies in energy. For the fraction above $w$, including the hole energy $.16963$ to leading order, Eq.~\eqref{eq:pm-positive} gives
\begin{equation}
 \frac{C(0)-W(w)}{C(0)}
 \ \ge\ 1-e^{2w}\frac{C(2)}{C(0)} .
 \label{eq:pm-singlet-heavy}
\end{equation}

Keep the constant gauge mode at zero on a slab of length four. Sample the links and all $8^3$ first-generation rotors with Eq.~\eqref{eq:pm-pressure} on the periodic lattice, using 14 sweeps and twice as many free starts as aligned or patterned starts. For the local term use all eight moving intervals per arc, sampling sites and color as in the sea test. On each of 12 independent histories per step size choose a random cell. Evaluate the hopping correction on a random octant and the full cell, subtracting the corresponding local term.

At equal time the local return on the full lattice cancels the local subtraction on the patch. Indeed the two spaces in Eq.~\eqref{eq:pm-wick} remain eigenspaces of Clifford matrices under both transfers. Rotations preserve this property, and sandwiching a band projector between two factors $e^{-\Lambda\delta t B(Y)}$ gives a multiple of another such projector by the Clifford relations. Let $u,v$ specify the forward subspace and the orthogonal complement of the backward subspace, respectively. Then $Q=(1+B(u))(1+B(v))/[2(1+u\cdot v)]$. The linear terms are off diagonal in particle and hole and the Clifford anticommutator fixes the real particle diagonal to $1/2$. Thus for $C(0)$ we need only the overlap at the insertion on the hopping patch.

On both patches keep the sign fit interval $[.36,3.25]$. Use two rotations per arc (every fourth moving interval), degree 29, the polar expansion through $D/2$ and the first forward sweep in Eq.~\eqref{eq:pm-iteration}. Repeat the first three histories with four rotations, degree 37, the $D^2$ term and three sweeps. Add the mean change to the original mean. For measurements $c_i$ and changes $\delta_i$, this sums the independent means of $c_i/4+\delta_i$ on the first three and $3c_i/4$ on the other nine. Add their sampling variances.

For the mirror wave $u=a_++m$, exact propagation on a patch would give $e^{4\Lambda}\|u(3)\|^2/\|u(1)\|^2\ge1$ since each interval has least singular value $e^{-h\Lambda}$. This ratio fell as low as $.599$ in the first calculation and $.915$ in the repeats. The calibration raised $C(2)$ by $.00028$--$.00062$ across the four cases.

On the history with the largest deficit ($h=.25$, $d=2$) the same Lanczos check at times $1,2,3$ gave low estimates near $.342$ and high ones between $2.87$ and $2.98$. At $.342$ the degree-29 polynomial gives $.936$. On the six patches checked across the two volumes the residual norms recomputed for the extreme Ritz vectors of $\mathcal A^2$ were below $.0003$. These spot checks need not find the true extrema.

We repeated this worst case without rescaling the wave. Use four rotations and raise the upper endpoint of the sign fit to $3.54527$, the norm of the flat kinetic part of $\mathcal A$ on the patch plus $1.01$. With degrees 69 and 89, polar expansions through $D^4$ and $D^6$ and three and five sweeps, respectively, the ratios are $1.00036$ and $1.00101$. The return $C(2)$ rises from $.00284$ to $.003767$ and $.003769$. On the worst of the original repeats ($h=.5$, $d=4$) the same refinements take the ratio from $.915$ to $.982$ and $.991$ and $C(2)$ from $.003829$ to $.003842$ and $.003845$. A deficit of about $1\%$ persists here. These two refinements with the wider interval test convergence only. The ensemble means below include the degree-37 calibration on three histories per case and use the original interval throughout.

We choose $w=1.2$, well above our window but below $\Lambda$. For a positive spectrum the last column gives a lower estimate from the right side of Eq.~\eqref{eq:pm-singlet-heavy} at the central values.
\[
\begin{array}{ccccc}
 h & \text{Patch side} & C(0) & C(2) & \substack{\text{Lower estimate}\\\text{above }1.2} \\
 \hline
 .5 &2&.52542(34)&.00575(26)&87.9\%\\
 .5 &4&.52594(49)&.00474(18)&90.1\%\\
 .25&2&.52561(31)&.00521(40)&89.1\%\\
 .25&4&.52744(70)&.00500(32)&89.5\%
\end{array}
\]
The source retains about half a unit of strength, with lower estimates of $88$--$90\%$ for the fraction at high energy under the same positivity assumption as on side 128.

\subsection{A test with arbitrary one-fermion wave functions}\label{sec:prmirror-bands}

An excitation concentrated on a few sites can have very little overlap with a plane wave. We now test every unit linear combination of creation and annihilation operators in the block sensitive to pairing, comprising all $\mathrm R'$ modes and the $\mathrm L'$ modes with $r\ge4$. We retain spatial propagation over the whole lattice by restricting the fermion states between changes of links to a single extra quasiparticle above a paired sea. In this valence approximation we vary the fermion wave function at fixed scalar input and omit propagation of additional pairs between link changes. We count only the mirror energy, omitting the free spectator energy for a charged source.

\lead{Transfer with one additional fermion}
The important effect of the sea here is that the extra particle can block a pair. To estimate it we use the rotor vacuum of Eq.~\eqref{eq:pro-model} in place of the conditional weight~\eqref{eq:pm-pressure}. We draw independent transverse waves with covariance~\eqref{eq:pm-maxwell}, omitting longitudinal fluctuations. Again the links fluctuate in $Y$ and are flat in the hopping. Use the same real scalar weight with or without the extra particle.

In a step $h$ make a gauge half-step, evolve the rotors for time $h$ at fixed links and make a second gauge half-step. During rotor motion the sea follows the negative band of $\mathcal A$. Assign the extra fermion energy $\Lambda$ and project the one-body rotation of Eq.~\eqref{eq:pr-transport} at each rotor replacement (reset) between the initial and final positive bands. This contraction reverses to its adjoint. If $|\mathcal A|>\gamma$ throughout the reset, $S_\gamma$ is saturated and the rotation already transports the positive band unitarily. Extending the prescription to unsaturated paths is a model assumption.

At a gauge half-step let $P_1,P_2$ project onto the initial and final positive bands. In a principal plane where the band turns by $\alpha$, the direct overlap $D_{21}=P_2P_1$ has singular value $\cos\alpha$. In the corresponding pair of fermion modes the new vacuum is a superposition of the old vacuum and the doubly occupied state, with amplitudes of magnitude $\cos\alpha$ and $\sin\alpha$. Occupying one mode blocks pairing and gives unit overlap. Thus the one-particle overlap \emph{relative to the vacuum} has gain $1/\cos\alpha$. Between the two bands this is $(D_{21}^\dagger)^{-1}$ when invertible. We expand this inverse, keeping $m$ corrections to the direct overlap,
\begin{equation}
 D_{21}\sum_{j=0}^m [P_1(1-P_2)P_1]^j,\qquad
 G_m(s)=\max_{0\le x\le s^2}\frac{(1-x^{m+1})^2}{1-x}.
 \label{eq:pm-block}
\end{equation}
The sum multiplies $\cos\alpha$ by $\sum_{j=0}^m\sin^{2j}\alpha$. Thus $G_m(s)$ bounds the squared gain if $s$ bounds every $\sin\alpha$, with the continuous convention at $x=1$. Writing the maximand as $(1-x^{m+1})\sum_{j=0}^m x^j$ gives $G_m(s)\le m+1$ even at $s=1$. The maximum occurs at $x=\min(s^2,x_m)$ with $x_4\simeq.739429$ and $x_{16}\simeq.925230$. Each truncation goes to its adjoint on reversal. Increasing $m$ allows more blocking at a single cut. Propagation of pairs between cuts, present in Eq.~\eqref{eq:pm-wick}, would require additional states.

\lead{Spectral weight from half a history}
A light line must survive Euclidean evolution. We bound how much of any source can survive by allowing the largest gain from blocking at every change of links. Write $T_0(t),T_1(t)$ for the vacuum and one-fermion transfers over time $t$, subtracting the vacuum ground energy in both. The gauge factors are adjoints with the exponential of a Hermitian rotor Hamiltonian between them, so each step is positive. We project after \emph{each} gauge half-step, even where two meet, so successive slices give powers of one transfer. Let $\phi$ be the normalized scalar state prepared by vacuum propagation from constant rotor wave functions and the free transverse vacuum. Inserting a unit column in particle--hole space and projecting onto the positive band defines a source $S$ of norm at most one.

Sample vacuum histories of duration $2t$ between copies of $\phi$. Propagate the source to the midpoint, dividing out the scalar weight and $e^{-\Lambda t}$, and call the result $v$. At fixed midpoint field its conditional mean times $e^{-\Lambda t}$ is $T_1(t)S\phi$ divided pointwise by $T_0(t)\phi$. The midpoint density is $|T_0(t)\phi|^2/\|T_0(t)\phi\|^2$. Using $\|T_0(t)\phi\|\le1$ and bounding the squared norm of a mean by the mean squared norm gives, for the one-fermion spectral projection through $w$,
\begin{equation}
 \begin{split}
 \|\Pi_{\le w}S\phi\|^2
 &\le e^{2tw}\|T_1(t)S\phi\|^2\\
 &\le e^{-2t(\Lambda-w)}\,\big\langle\|v\|^2\big\rangle
 \le e^{-2t(\Lambda-w)}\left\langle\prod_j G_m(s_j)\right\rangle .
 \end{split}
 \label{eq:pm-mid}
\end{equation}
The first inequality is the spectral theorem as in Eq.~\eqref{eq:pm-positive}. The last uses contractivity of the reset matrices and permits a different maximally amplified wave on every gauge half-step $j$ in the first half of the history. We never divide by the projected source strength. The inequalities concern exact averages in the valence model for the specified scalar input. We check saturation on sampled paths and estimate the final average statistically.

\lead{Checking rotations and energies}
A sensitive calibration again calls for longer fermion wavelengths than those of the $32^3$ or $48^3$ box. In addition to antiperiodic fermions on each box, repeat its boson background four times per axis. Check all 64 Bloch sectors with phases $(2j+1)\pi/4$, $j=0,\ldots,3$, across one copy, pairing opposite momenta in the doubled description. This retains the boson correlations of the smaller box. A sterile $\mathrm R'$ with positive energy spinor at $q=(1,-1,-1)\pi/(4n)$ needs no spectator. With pairing off it has unit residue and energies $.21467$ and $.03958$, respectively, from the second term in Eq.~\eqref{eq:pm-off} with $n$ replaced by $4n$.

We need two numerical tests. First check $\mathcal A^2>\gamma^2$ on the pairing-dependent block at the link changes and along every continuous rotor arc. Remove the decoupled $\mathrm L'$ modes below $r=4$ before testing. Use bounds on nearest-neighbor chords as in Sec.~\ref{sec:practical-flat}, now with the actual transported orientations. For finer tests subdivide each of the eight moving intervals. Let $A_*$ be the matrix at the subinterval midpoint and $F$ diagonal, bounding $|Y-Y_*|^2$ on $\mathrm R'$ and zero elsewhere. Only $8\times256$ primed sites can change. Since $(\mathcal A-A_*)^2\le F$, completing a square gives the sufficient test
\begin{equation}
 \mathcal A^2\ \ge\ (1-\lambda)(A_*^2-F/\lambda)>\gamma^2 ,
 \qquad 0<\lambda<1 .
 \label{eq:pm-interval}
\end{equation}
First try bounds on the chords over a whole reset. If these fail, bisect unresolved parts of each moving interval. In Eq.~\eqref{eq:pm-interval} we test $A_*^2-F/\lambda>g^2$ with $(\lambda,g)=(.72,.085)$, $(.48,.057)$ or $(.29,.048)$, all giving $(1-\lambda)g^2>\gamma^2$. Here $g$ is a trial gap. For the fourfold repetition of side 32 we can lower the respective trial gaps to $.080,.0558,.0478$ while retaining the required margin. On one moving interval each $Y$ is the normalization of a constant plus a weighted face orientation, itself a normalized linear interpolation between two poles. To construct $F$ one can bound the speed at each normalization by the incoming speed divided by the minimum length (Sec.~\ref{sec:practical-pairing}). Multiply the final bound by half the subinterval length to bound $|Y-Y_*|$. Another choice is the larger of the two endpoint displacements. Indeed, write the unnormalized vector as $Z(\theta)=B+w e(\theta)$, where $e$ describes the shorter circular arc, of length at most $\pi/2$, and $B\cdot e\ge0$. The derivative of $\widehat Z(\phi)\cdot\widehat Z(\theta)$ for $\phi<\theta$ has sign opposite to $(Z(\phi)\wedge Z(\theta))\cdot(Z(\theta)\wedge Z'(\theta))$. In the arc plane the oriented areas are nonnegative, and the remaining contribution is $w^2|B_\perp|^2\sin(\theta-\phi)\ge0$, with $B_\perp$ perpendicular to this plane.

To reduce the matrix size, take the Schur complement in the $\mathrm L'$ input $u$. Use the notation of Sec.~\ref{sec:practical-flat}. At each momentum the remaining form on $v,w$ is
\[
 \begin{split}
 (v,w)^\dagger M_g(v,w)=\min_u\big\{&
 \|-su+zp^2v\|^2+\|zp^2u+b_{\rm R}v+w\|^2\\
 &-g^2(\|u\|^2+\|v\|^2)\big\}.
 \end{split}
\]
Here $u=0$ below $r=4$. Keep $v,w$ independent in the Fourier transform, then set $w=Tv$ in position space and subtract the diagonal $F/\lambda$ on $v$. The same reduction applies to the angle tests below with a different diagonal and $g=0$.

To avoid a solve on the entire lattice we bound the contribution from most sites by nearest-neighbor inequalities. For example, write $W=A+iB$ with $A,B$ Hermitian and use the short-range matrix
\[
 N=\tfrac12\begin{pmatrix}-A&B\\B&A\end{pmatrix},\qquad
 c M_g\ge \tfrac12 H I+N+\eta(N+\tau I)^2 .
\]
For the three local gap tests in order take $(c,\eta,\tau)=(2.6,.55,.55)$, $(5.2,2,.5)$ and $(6.9,2.7,.5)$. Set the scalar $H$ to twice the minimum eigenvalue of $cM_g-N-\eta(N+\tau I)^2$ over the momentum grids, less $10^{-8}$ for roundoff. For unit orientations the first term gives $H\|v\|^2$. The diagonal subtraction on $v$ also acquires the factor $c$. Bound exterior bonds in $N$ by the chord estimate of Sec.~\ref{sec:practical-flat} and retain squared rows of $N+\tau I$ supported inside the region requiring a spectral test. Enlarge that region if necessary. A sharper version keeps the positive Fourier remainder after subtracting a local lower bound (for instance $K=1.45 M_g-N-.745 I/2$ when positive). For a positive remainder $K$ and restriction $J$ to the retained sites, minimizing over its exterior gives $(JK^{-1}J^\dagger)^{-1}$ there. This includes propagation through the entire box. One can also test the full Schur complement directly.

For numerical tests of positivity on the retained sites we used conjugate gradients in double precision from zero, with one complex Gaussian right hand side of unit variance per component. We allowed 60 iterations in the initial sparse tests and 100 in tests including the full kinetic term. While search curvatures are positive, the residual component along a nonpositive eigenmode cannot decrease in magnitude. Indeed the search direction on that mode adds a nonnegative multiple of its predecessor to the residual. For the absolute norm of the recursively updated residual, require
\[
 \|r\|+\delta < .999\sqrt{-\log(1-3\times10^{-9})}
 \simeq 5.47\times10^{-5}.
\]
Here $\delta$ allows for numerical error. For step length $a_j$, direction $p_j$, matrix product $y_j$ and next direction $p_{j+1}=r_{j+1}+\beta_jp_j$, take $d_0=1$, $d_{j+1}=1+\beta_jd_j$. Starting at zero, add to $\delta$ at each step
\[
 \frac{10^{-9}a_j\|p_j\|+10^{-14}(\|r_j\|+a_j\|y_j\|)}
 {\min(1,a_jd_j)}
 +10^{-14}\frac{\|r_{j+1}\|+\beta_j\|p_j\|}{d_{j+1}},
\]
omitting the second term on the final step. These are floating-point allowances. We did not independently recompute the final residual. In exact arithmetic the squared initial component on a fixed mode has a unit exponential distribution, giving a nominal miss probability at most $3\times10^{-9}$ per fresh test.

Second, at each gauge half-step estimate a common upper bound $s$ on $\|P_1-P_2\|$ over the sectors. With $A_1,A_2$ the two invertible raw matrices, $\Delta=A_1-A_2$ has square $|Y_1-Y_2|^2$ on $\mathrm R'$ and zero elsewhere. For small changes we use, for example, the endpoint tests $\Delta^2\le4b_i^2 A_i^2$ with $2b_i$ an upper bound on $\|\Delta A_i^{-1}\|$. These give $s=\min(1,\sqrt{b_1b_2})$. Three-lines interpolation gives $\||A_1|^{-1/2}\Delta|A_2|^{-1/2}\|\le2\sqrt{b_1b_2}$. Between opposite signs divide its entries by two and multiply by $2\sqrt{ab}/(a+b)$ to recover the overlaps up to sign, with $a,b$ the absolute eigenvalues. These blocks give the principal sines. The multiplier contracts the norm since it comes from inner products of unit functions $\sqrt{2a}\,e^{-at}$ on $t>0$.

For larger changes we also use
\begin{equation}
 (A_1-A_2)^2\le u^2(A_1+A_2)^2,\quad 0\le u\le1
 \quad\Longrightarrow\quad \|P_1-P_2\|\le \sin(\arctan u) .
 \label{eq:pm-angle}
\end{equation}
Put $\rho=(1-u^2)/(1+u^2)$. Expansion and $(|A_1|-|A_2|)^2\ge0$ give $\{A_1,A_2\}\ge\rho\{|A_1|,|A_2|\}$. On either sign space of $A_1$ the compression of $\pm A_2-\rho|A_2|$ is then nonnegative, since its anticommutator with $|A_1|$ is nonnegative. Invert the anticommutator by integrating conjugation by $e^{-t|A_1|}$ over $t>0$. In a principal plane let $a,b$ be the expectations of $|A_2|$ in the directions belonging to the positive and negative sign spaces of $A_2$. The two sign directions of $A_1$ are rotated by $\alpha$ relative to these. Adding the two inequalities gives $(a+b)\cos(2\alpha)\ge\rho(a+b)$. For a sharper estimate we can insert a matrix at an intermediate orientation and add the two angle bounds before taking the sine, capping the angle at $\pi/2$. This changes no propagation step. These sufficient tests can overestimate the actual angles. A direct spectral calculation can use $\|P_1-P_2\|$ itself.

We first used endpoint estimates, resolving up to 128 sites with the largest changes separately by a Schur complement. For an initial $s>.35$ we also tried Eq.~\eqref{eq:pm-angle}, decreasing $u$ through $1,.85,.70,.60,.50,.40,.32,.25$ while the tests passed. This amounts to testing the square of the matrix at the \emph{unnormalized} mean orientation against $\Delta^2/(4u^2)$. We also tried an intermediate unit field $\widehat{(1-f)Y_1+fY_2}$ with $f=.5$ and, for difficult cases, $.38,.62$. For a one-sided comparison with such a reference $A_*$, the test $(A_i-A_*)^2\le b^2 A_*^2$, $b<1$, gives an angle at most $\tfrac12\arcsin b$ by the same argument, now with $\rho=\sqrt{1-b^2}$. We keep the smallest passing estimate, using $s=1$ if none improves on it. The tests can give $s=1$ even when the overlap is invertible. Then $1/(1-s^2)$ gives no finite bound uniform in $m$. We therefore average at fixed order in the overlap expansion.

\lead{Volume and resolution}
We first enlarge the box at fixed spacing, $w=.54$ and $t=4$. Use one generation with $xyz$ transport, the others related by cyclic permutation in this approximation. For Eq.~\eqref{eq:pro-history} use a slab of length 14 and 72 sweeps with 39 proposals per node per sweep. Take one history per start of Sec.~\ref{sec:prrotor-correlations} in each volume, leaving three units of vacuum preparation at either end. Compare $h=.25$ and $.125$ on the same continuous rotor histories, drawing intermediate gauge fields from the conditional Gaussian law. On side 32 add an independent sample at $h=.25$ with six histories per start. The saturation tests passed throughout the $15\,967$ and $53\,095$ resets on sides 32 and 48 at both steps, and the $94\,413$ resets in the additional sample.

\begin{table}[t]
\caption{Upper estimates of low-energy strength (percent per unit source) in the valence approximation, Eq.~\eqref{eq:pm-mid}. At fixed spacing $(w,t)=(.54,4)$. At matched scales use $(.54,2.5)$ on side 32 and $(.360322,3.74665)$ on side 48. We use $G_m(s)$ of Eq.~\eqref{eq:pm-block} at each gauge half-step, keeping $m$ corrections to the direct overlap. Jackknife errors describe sampling only. The last sample is independent.}
\label{tab:pm-spectrum}
\centering
\begin{tabular}{ccc cc cc}
\hline\hline
 & & & \multicolumn{2}{c}{Fixed spacing} & \multicolumn{2}{c}{Matched scales}\\
 $n$ & $h$ & Histories & $m=4$ & $m=16$ & $m=4$ & $m=16$\\
\hline
32 & .25  & 4 & .094(8) & .094(8) & 1.25(4) & 1.25(4)\\
32 & .125 & 4 & .180(22) & .181(23) & 1.55(9) & 1.55(9)\\
48 & .25  & 4 & .56(16) & .57(17) & .195(49) & .197(51)\\
48 & .125 & 4 & $2.2\pm1.0$ & $4.5\pm3.3$ & .77(37) & $1.6\pm1.2$\\
\hline
32 & .25 & 24 & .253(91) & $1.3\pm1.1$ & 1.97(23) & 2.34(48)\\
\hline\hline
\end{tabular}
\end{table}

To compare approximately the same physical volume at two spacings, match the lowest transverse energy. The ratio $\sin(\pi/32)/\sin(\pi/48)=1.49866$ converts $w=.54$, $t=2.5$ on side 32 to $w=.360322$, $t=3.74665$ on side 48. Use the final portion of each half-history ending at its midpoint. On side 48 use $t=3.75$ in Eq.~\eqref{eq:pm-mid}, then raise the result \emph{after averaging} to $3.74665/3.75$ by log convexity of the spectral integral and the unit input bound. The bare coupling is unchanged. Vacuum preparation now lasts $4.5$ and $3.25$ respectively, so this comparison assumes adequate projection.

Of $1536$ gauge half-steps, $159$ had an initial estimate above $.35$. On five the initial tests gave only $s=1$. Using Eq.~\eqref{eq:pm-angle} on each side of the pointwise unit bisector $\widehat{Y_1+Y_2}$ gave upper bounds, rounded up, of $.933$ on side 48 and $.842$, $.984$, $.874$ and $.892$ in the additional sample on side 32. We use the unrounded refined values in both columns of each comparison.

The number of random solves varies because of the subdivisions and the reuse of unchanged local matrices. For example, the first pass over the $15\,967$ resets on side 32 at $h=.25$ used $1740$ random tests. The bisector refinements for the five exceptional half-steps used $257$ tests, including unsuccessful trials. These counts cover only those stages. We lack a total for all adaptive solves, so the per-test miss probability gives no simultaneous confidence level here.

The sample means in Table~\ref{tab:pm-spectrum} are small compared with a pole of unit residue. Since $G_m(s)$ is nondecreasing in $m$, the column for sixteen corrections also bounds the estimates at every lower order. For example, at matched scales eight corrections give $1.11(69)\%$ on side 48 at $h=.125$ and $2.21(38)\%$ in the additional sample on side 32. The step dependence on side 48 and the sensitivity to rare histories preclude a precise percentage. We obtain no bound on the spectral weight for the untruncated inverse from this comparison.

At fixed spacing in the last sample the products of the 32 squared gain bounds average $7.25$ and $36.21$ for four and sixteen corrections, respectively. Multiplication by $e^{-8(\Lambda-.54)}\simeq.0003484$ gives $.253\%$ and $1.26\%$. One history gives products of $66.78$ and $755.48$, accounting for $87\%$ of the latter sum. On one half-step the two angles to the bisector were bounded by $.695$ radians each, giving $s=\sin(1.39)$ and squared gains up to $2.33$ and $7.19$. Even the four-correction estimate on this history is $2.33\%$, against a median $.15\%$. At fixed gauge field we substituted a fresh uniform orientation for one rotor during each of two large excursions, adding a reset in the second case to restore the outgoing value. The four-correction estimate fell to $.45\%$ on changing the first excursion and $.12\%$ on changing both.

The same large rotation that favors blocking can suppress the history in the vacuum. We therefore checked how the first substitution changes the absolute vacuum overlap on the antiperiodic $32^3$ box. Across the two gauge half-steps at time $.5$, put $D_*=\sum\operatorname{Tr}(P_1-P_2)^2$. Each canonical pair of angle $\theta$ costs $-\log|\cos\theta|$ in log amplitude and contributes $4\sin^2\theta$ to $D_*$ including Nambu doubling. Our odd degree-43 minimax fit $p$ to the sign gives $.952<|p|<1.048$ on the tested bands $.225\le|u|\le3.96048$ (rounded). Sum squared Frobenius norms of changes in $p(\mathcal A)$ and $p(\mathcal A)^2$, calling the sums $R,S$. In the two eigenbases, same-sign pairs contribute at most $S/(4\cdot.952^2)$ to $R$ by difference of squares. Opposite signs then give
\[
 \frac{R-S/(4\cdot.952^2)}{4\cdot1.048^2}
 \le D_*\le \frac{R}{4\cdot.952^2}.
\]
Two unit-variance complex Gaussian probes gave $R=3108,3091$ and $S=129.47,129.19$ originally. After substitution they gave $R=1427.43,1427.82$, with $s\le.30$. At the probe means the original cost is at least $D_*/8\simeq87$ using the lower estimate. The replacement costs at most about $52$ using the chord of $-\tfrac12\log(1-z)$ for $0\le z=\sin^2\theta\le.09$. This comparison leaves the probability of such excursions in the interacting vacuum uncertain. We retain the original history at full weight.

\SupplementSection{Real-time conversion of a gauge wave}{sec:prwave}

Suppressing the mirror signal would be of little use if the light fermions also decoupled from the gauge field. We can test both the strength and the handedness of their interaction by letting a transverse gauge quantum convert into a fermion--antifermion pair. We superpose the wave with a pair of the same total momentum. The amplitude for conversion then interferes with that of the pair already present. Reversing the sign of this seed amplitude and subtracting the two pair counts isolates interference whose leading term is linear in the gauge coupling.

For the practical $\mathrm{SU}(5)$ Hamiltonian of Sec.~\ref{sec:practical} we take $n=32$, $g_0=0.01$ and $a=1$. A wave of energy $0.479$ and a pair of energy $0.492$ leave room below $0.54$ for the excitation needed to make each a singlet. Their small detuning allows interference over several light-crossing times. We first define the interference measurement and compute the leading conversion vertex. A separate probe with a static charge tests the sign of the current in the interacting vacuum. We then estimate the contrast with dynamical uniform gauge fields and compare the propagation of an unfiltered pulse at fixed uniform field with the continuum.

\subsection{A pair counter sensitive to handedness}\label{sec:prwave-detector}

We choose the momenta so that a reflection preserves the pair and reverses one polarization of the wave. Take particle, antiparticle and wave momenta
\begin{equation}
 p=\frac{\pi}{n}(3,1,1),\qquad q=\frac{\pi}{n}(1,1,1),\qquad k=p+q .
 \label{eq:pw-mom}
\end{equation}
The antiparticle is a hole in the negative-energy mode at $h=-q$. The wave has frequency $\omega_k=|\widehat k|$ with $\widehat k_i=2\sin(k_i/2)$. Write $\ell$ for the unit vector along its group velocity $\nabla_k\omega_k$. The transverse polarizations
\begin{equation}
 \epsilon_o=(0,1,-1)/\sqrt2,\qquad
 \epsilon_e=\epsilon_o\times\widehat k/\omega_k
\end{equation}
are odd and even under interchange of $y$ and $z$. The momenta and $\ell$ are even.

A spatially uniform gauge excitation can supply the compensating color without changing the momentum. We use the same excitation for both amplitudes to preserve their overlap. In Coulomb gauge near the trivial connection write the uniform link as $\exp(i s Z_i)$, with $s=g_0^{2/3}/n$, $Z_i=\sum_{b=1}^{24}Z_i^b t^b$ and $\operatorname{tr}(t^bt^c)=\delta^{bc}/2$ in the fundamental. Section~\ref{sec:prwave-soft} derives this scale. Let $\Omega(Z)$ be the uniform-field vacuum wave function and put $Z_v=\sum_i v_i Z_i$. For the wave of color $b$ take the coefficient $Z_\ell^b\Omega(Z)$. For the pair in representation $r$ use the color matrix $T_r(Z_\ell)\Omega(Z)$, with $T_r(Z_\ell)=\sum_bZ_\ell^b T_r^b$ in terms of its generators. Both contractions are invariant under the remaining common gauge rotation. Call the separately normalized wave and pair states $|G\rangle$ and $|B\rangle$.

\lead{Preparing the two components}
The interference requires a phase convention for both states. The microscopic source for $|B\rangle$ is the spin-independent density
\begin{equation}
 \sum_{A,r} \mathrm L_{A,r}^\dagger(p)\,T_r(Z_\ell)\,\mathrm L_{A,r}(h),
 \label{eq:pw-source}
\end{equation}
with the spin indices contracted, summing over generations $A$ and $r=\mathbf{10},\overline{\mathbf5}$. Its pair-creation term on the free sea fixes the phase of $|B\rangle$. For $|G\rangle$ use the transverse vector potential with real polarization and the color contraction above. Use the Fourier phase $e^{-ik\cdot(x+\mathbf e_i/2)}$ on link $(x,i)$. The adjoint Fourier component creates momentum $k$.

For a gauge-invariant definition of the sources and counter, transport all fields to a root along a spanning tree. Let $B_i(x)$ be the traceless part of $(U_i(x)-U_i(x)^\dagger)/(2i)$ in this frame. Rotate by site matrices $\exp(i\theta)$, choosing $\theta$ so that $B_i-\nabla_i\theta$ has zero backward divergence, with $\nabla_i$ the forward difference. Omit the constant mode in this Poisson solve, recompute $B_i$ and repeat for four solves in total. Transform the fermions accordingly. Use the mean of $B_i$ divided by $s$ for $Z_i$ and the nonzero transverse Fourier component for the wave. Each step commutes with common color conjugation. The first solve gives Coulomb gauge to linear order near the identity, up to a common rotation. Average the counts over trees related by reflection.

A pair inadvertently prepared with the wave could mimic conversion. We therefore use an occupation test, or tag, for each component. At each selected momentum sum the $\mathrm L$ occupation over spins, colors and species and subtract $45$, one occupied spin state per color and generation in the free sea. For the wave require zero excess at $q$ and $h$ to veto both orderings of the pair. For the pair require excesses $+1,-1$ at $p,h$, respectively. These projectors $P_G,P_B$ are orthogonal by the occupation at $h$. The ordering matters because the two assignments of momenta give opposite interference for the polarization normal to the plane of the pair. At leading order without recoil (Sec.~\ref{sec:prwave-current}), averaging the two experiments with $p,q$ exchanged in both seed and count at fixed phase would erase the odd contrast.

A microscopic prescription is to apply each source to the vacuum, filter the microscopic excitation energy with the profiles of Sec.~\ref{sec:prwave-bounds} and check the tag coherently, without recording which component passed. Call the separately normalized packets $|g\rangle,|b\rangle$. For relative phase $\phi$ prepare
\begin{equation}
 |\psi_\pm\rangle=\frac{|g\rangle\pm e^{i\phi}|b\rangle}{\sqrt2}.
\end{equation}
Let $p_G,p_B$ be the separate success probabilities, including sources, filters and tags. With control amplitudes proportional to $1/\sqrt{p_G}$ and $\pm e^{i\phi}/\sqrt{p_B}$ the common success probability is $2/(p_G^{-1}+p_B^{-1})$. The tags let us erase the control coherently.

Let $H_*$ be the propagation Hamiltonian with the vacuum energy subtracted. A common filter keeps both preparations in the same low-energy window. A tighter cut in the final pair sector limits the energy left for accompanying excitations. Apply $F=F(H_*)$ of amplitude one through $0.534$, zero from $0.54$ and between zero and one elsewhere. At time $T$ count the ordered pair. Our energy-resolved counter $M_B$ projects onto energies through $0.518$ of $P_BH_*P_B$ restricted to $P_B$. We also use the inclusive counter $M_B=P_B$. Both sum over the final uniform field. We quote probabilities per prepared $|\psi_\pm\rangle$, counting a subsequent failure of $F$ as zero. Subtracting the probability for $|\psi_+\rangle$ from that for $|\psi_-\rangle$ gives
\begin{equation}
 {\cal A}(T)=-2\operatorname{Re}\left[e^{-i\phi}
 \langle b|F e^{iH_*T} M_B e^{-iH_*T} F|g\rangle\right].
 \label{eq:pw-count}
\end{equation}
On the spectral subspace $P$ of $H_*$ through $0.54$, the effect $PM_BP$ gives the same count. Using the positive square roots of this effect and its complement within $P$ keeps both outcomes in the window.

For $\epsilon_o$ the reflection interchanges the two preparations up to an overall phase. Thus a reflection-symmetric theory and apparatus give zero contrast. A vectorlike control must include the reflected species with equal weight in source and counter. A nonzero contrast tests the handedness of the seeded species and cannot exclude an additional reflected family omitted from the seed. Reflecting the chiral Hamiltonian, including the auxiliary transport paths, reverses the signal at fixed $\phi$. We assume no reflection symmetry of a single generation's auxiliary grid.

\subsection{The transverse matrix element}\label{sec:prwave-current}

To compare the coupling with its continuum value we compute the leading conversion vertex from the lattice hopping. All eight momenta $k'$ obtained by choosing each component from $h$ or $p$ have $|k'|<0.5$. Here the light field is purely $\mathrm L$ with Hamiltonian
\begin{equation}
 H_{\mathrm L}(k')=-\varepsilon(|k'|)\,\boldsymbol\sigma\cdot k'/|k'| .
\end{equation}
We use the dispersion $\varepsilon$ of Eq.~\eqref{eq:pr-light}. The pairing and rotor transport act only on primed fields and give no vertex between these legs, even as the pairing field fluctuates.

Summing midpoint phases along a straight segment of a hopping path gives a divided difference. Measure phases from the start of an axial block. For a displacement $d_i$ its linear response to a unit link angle of momentum $k$, with the color matrix stripped off, is
\[
 i\sum_{m=0}^{d_i-1}e^{ik_i(m+1/2)}
 =\frac{e^{ik_i d_i}-1}{2\sin(k_i/2)}
\]
for $d_i>0$, with the same quotient for the reversed hop at negative $d_i$. In axis ordering $\tau$ let $h_{\tau i}$ have the components of $h+k$ on axes preceding $i$ and of $h$ elsewhere. With $e_i$ the coordinate unit vector, the spin part of the current is
\begin{equation}
 J_i(h,k)=\frac16\sum_\tau
 \frac{H_{\mathrm L}(h_{\tau i}+k_i e_i)-H_{\mathrm L}(h_{\tau i})}{2\sin(k_i/2)} .
 \label{eq:pw-current}
\end{equation}
Use the derivative at $k_i=0$. Ordinary hopping averages over all six orders. The sum $\sum_i\widehat k_i J_i=H_{\mathrm L}(p)-H_{\mathrm L}(h)$ telescopes, checking the longitudinal normalization.

Let $u_+,u_-$ be normalized positive- and negative-energy spinors at $p,h$, respectively. The density overlap $\rho=u_+^\dagger u_-$ has magnitude $0.967$. The phase of the seed in Eq.~\eqref{eq:pw-source} thus fixes the conversion matrix element to be
\begin{equation}
 V_\epsilon=g_0\sqrt{\frac{6}{2\omega_k n^3}}\,
 \frac{\rho^*}{|\rho|}\,u_+^\dagger(\epsilon\cdot J)u_-,
 \qquad v_\epsilon=|V_\epsilon| .
 \label{eq:pw-v}
\end{equation}
Indeed $\sum_{A,r}\operatorname{tr}(T_r^bT_r^c)=6\delta^{bc}$. Absorb the phase $\rho/|\rho|$ into the pair basis. Then the map $C$ taking color $b$ to the direct sum of matrices $T_r^b/\sqrt6$ is an isometry, with $C|G\rangle=|B\rangle$ in this phase convention for fixed polarization. The factor $(2\omega_k n^3)^{-1/2}$ normalizes one transverse quantum.

We find $V_o=-3.507\times10^{-5}i$ and $V_e=-1.083\times10^{-5}$. Interchanging $p,q$ conjugates these amplitudes. The two spinors exchange roles and the oddness of $H_{\mathrm L}$ makes the reversed sequence of momentum corners give the same Hermitian current. Replacing $\varepsilon(r)$ by $r$ and $\widehat k$ by $k$ throughout, including in the divided difference and the polarization, gives the continuum comparison at the same volume. The lattice magnitudes are $99.8\%$ and $95.4\%$ of their continuum values.

The common cost of screening cancels from the detuning $\Delta=\varepsilon(|p|)+\varepsilon(|h|)-\omega_k\simeq0.01373$. Without recoil or filters the first-order transition relative to free pair propagation is $-iV_\epsilon\int_0^T e^{i\Delta t}dt$. Thus $\phi=\Delta T/2$ for $\epsilon_o$ and $\phi=\Delta T/2-\pi/2$ for $\epsilon_e$ give
\begin{equation}
 {\cal A}_\epsilon^{(1)}(T)=2v_\epsilon T\,\operatorname{sinc}(\Delta T/2),
 \qquad \operatorname{sinc}x=\sin x/x .
 \label{eq:pw-sinc}
\end{equation}
At $T=64$ the odd contrast is about $0.0043$. This estimate requires coherence of the two amplitudes.

\lead{A separate current test with a static charge}
We can test the sign of the $\mathrm L^\dagger\mathrm L$ hopping current in the interacting vacuum without assuming decoupling of the heavy sector. Here the observable is a signed spectral response of a single smeared fermion neutralized by a static charge. We compare two ways of preparing this singlet. In one we act on the orbital with a variation of the $\mathrm{LL}$ hopping. In the other we act on its spin with the left-handed current of a smooth packet. Their interference in a low-frequency window measures how much of the current survives there and with which sign.

Let $c(u)$ annihilate an $\mathrm L$ fermion in the orbital $u$. In the physical vacuum $\Omega_{\rm vac}$ combine addition and removal as
\[
 \Phi(u)=c^\dagger(u)|\Omega_{\rm vac}\rangle\oplus
 \overline{c(u)|\Omega_{\rm vac}\rangle}.
\]
Before propagation contract the root color of the transporters in $u$ with a static charge in the conjugate representation for addition and the original representation for removal. We suppress these singlet contractions. Complex conjugation makes the removal branch linear in $u$. For the excitation Hamiltonian $H_s$ include the static charge, subtract its bare rest energy and the original vacuum energy, and take the negative complex conjugate on the second branch. The window is $\Pi=1_{|H_s|\le W}$ with $W=.54$.

To favor low energies we attach an even product envelope $a_l a_m a_r$ to the root and smooth it by gauge-covariant hopping. In the chosen order of axes transport the root color to displacement $(l,m,r)$ along $x^{l-i}y^{m-j}z^r y^j x^i$, averaging independently over nearest integers $i,j$ to $l/2,m/2$. Multiply by the envelope to obtain the seed $K$. Include antiperiodic signs throughout.

For a covariant unit shift $T_i$ write $\operatorname{Re}T_i=(T_i+T_i^\dagger)/2$, $\Delta_i=1-\operatorname{Re}T_i$ and $\Delta_{\rm lat}=\sum_i\Delta_i$. Average coherently over nonbacktracking walks of seven and eight steps with equal weight for the two lengths. This gives $F_{\rm orb}=P(\Delta_{\rm lat})K$. Section~\ref{sec:prwave-packet} specifies the envelope coefficients and walk polynomial $P$.

On $32^3$ at $g_0=.01$ average inner products over the root and six orders of the seed axes, with normalized color trace at the root. Divide the smeared orbital $F_{\rm orb}$ by its rms norm in the vacuum to obtain $u$. This divisor is independent of the link configuration. By anticommutation the averaged Gram matrix of the two spin columns of $\Phi(u)$ in a common spin frame is then $I_2$. We use $(A,B)=\tfrac12\operatorname{tr}(A^\dagger B)$ to average over spin.

\lead{Transverse variations}
A plane wave need not be covariantly transverse. We use closed lines that support a transverse variation even in a fluctuating field. The momentum $k$ of the conversion experiment satisfies $k_y-k_z=-k_x+k_y+k_z=0$. Accordingly, repeat the steps $(y,-z)$ or $(-x,y,z)$ around the torus 32 times, using each distinct translate once. Starting points differing by a whole period of the steps give the same line. For the second choice average also over $y\leftrightarrow z$. On each line take four Cartan generators commuting with its holonomy, with $\operatorname{tr}_{\mathbf5}(t_b t_c)=\delta_{bc}/2$. Average over the freedom of choice at a degeneracy. Parallel transport each generator along the line. The incoming and outgoing variations cancel in Gauss's law, including at closure.

Let $x_0$ be the midpoint of the first step. The phase $e^{ik\cdot x_0}$ is constant from one period to the next. For a link based at $y$ traversed with sign $\varsigma=\pm1$ use the two real quadratures of $\delta U_{y,i}=i\varsigma g_0 e^{ik\cdot x_0} t_b(y)U_{y,i}$. At each output site $x$ on the line multiply the negative variation of the $\mathrm{LL}$ hopping by the transported generator in the fermion representation on that same line and $e^{-ik\cdot x}$. The minus sign converts the left-handed vertex of Eq.~\eqref{eq:pw-current} to a spin analyzer approaching $+\boldsymbol\sigma$ for a smooth fermion. Take the even part in $k$ and sum over generators and lines. Divide by $g_0$, the sum of Cartan squares ($.4$ or $.6$ in the $\overline{\mathbf5}$ or $\mathbf{10}$) and the respective geometric factor $l_1=\sqrt2$ or $l_2=\sqrt{1+2\cos^2(\pi/32)}$.

Vary only the hopping, holding the generators and the source fixed. To see the origin of the geometric factors, add the signed step vectors weighted by the cosine of each midpoint phase relative to $x_0$. This gives $(0,1,-1)$ and $(-1,\cos(\pi/32),\cos(\pi/32))$. Their lengths are $l_1,l_2$, and their unit directions are $\eta_1=\epsilon_o$ and $\eta_2=-\epsilon_e$. Averaging over the two orders of $y,z$ on the second path cancels the sine of the relative phase. With $d_{ij}=(\eta_j)_i\cos(k_i/2)$, the nearest-neighbor sine term gives $\sum_i\sigma_i d_{ij}\operatorname{Re}T_i$ acting on the orbital. Let $u'_j$ be the orbital obtained by applying the full normalized variation to $u$. For the current insertion take $\mathcal J_j=\Phi(u'_j)/|d_j|$. Compare with $S_j=\Phi(u)\boldsymbol\sigma\cdot d_j/|d_j|$. The interference
\[
 G_j=\frac{\operatorname{Re}(S_j,\Pi\mathcal J_j)}{\|\Pi S_j\|^2}
\]
is $+1$ for the nearest-neighbor left vertex on an ideally smooth orbital. The numerator is one quarter of the difference of the powers of $S_j\pm\mathcal J_j$ in the window. Each variation is analyzed with the generator on its own closed line, so we can sum this interference numerator line by line. The power of $\mathcal J_j$ itself requires adding these amplitudes coherently before squaring. A plane wave can correlate a variation on one line with an analyzer on another.

\lead{Strength and sign}
Two quantities measurable in a prepared vacuum control the interference. The second spectral moment $m_2=\|H_s\Phi(u)\|^2$ limits the power outside the window. The rms distortion $b$ under symmetric shifts, $b^2=\sum_i\|\Phi(\Delta_i u)\|^2$, limits the error in replacing the nearest-neighbor vertex by its smooth value. Let $p_j$ bound the norm of the contribution beyond the sine hopping before division by $|d_j|$. By spectral projection, Pauli orthogonality and Cauchy--Schwarz, for $m_2<W^2$,
\begin{equation}
 \|\Pi S_j\|^2\ge A=1-m_2/W^2,\qquad
 |G_j-1|\le\frac{\|\mathcal J_j-S_j\|}{\sqrt A}
 \le\frac{p_j+b\max_i|d_{ij}|}{|d_j|\sqrt A}\equiv\frac{\delta_j}{\sqrt A}.
 \label{eq:pw-static}
\end{equation}
Sections~\ref{sec:prwave-vacuum} and~\ref{sec:prwave-packet} estimate these moments using numerical bounds on the vacuum fluctuations, including the electric response of the transporters. With $p_1\le.075$, $p_2\le.079$ we obtain
\[
\begin{array}{c|cc|c|cc}
 &m_2\ \text{upper}&b\ \text{upper}& A\ \text{lower}&
 |G_1-1|\ \text{upper}&|G_2-1|\ \text{upper}\\ \hline
 \overline{\mathbf5}&.08006&.07284&.725&.149&.144\\
 \mathbf{10}&.10167&.09273&.651&.175&.166
\end{array}
\]
With these moment estimates we find the left-handed sign for both representations and both polarizations. The interference per unit light-source power in the window is within $18\%$ of its smooth-packet value. The coherent current source itself has at least $60\%$ and $51\%$, respectively, of its power in the window. Indeed its angle to the low-frequency subspace is at most $\arcsin\delta_j+\arccos\sqrt A$ by comparison with $S_j$. This probe can include elastic response and can miss mirror species outside the selected current. It determines neither an on-shell residue nor the error in the pair count.

There is a simple way to isolate what this probe tests. Hold the orbitals fixed and take a finite difference $\Delta$ of the full matter Hamiltonian between two link backgrounds. Then
\[
 \{c(v),[\Delta H_{\rm m},c^\dagger(u)]\}
 =\langle v,\Delta h_{\rm LL}u\rangle .
\]
The pairing and rotor terms drop out before taking a derivative. A charged composite with little overlap with these sources could still contribute to vacuum polarization. Testing this would require varying the links throughout the Hamiltonian and including the contact term, as in Sec.~\ref{sec:gs}.

\subsection{Motion of the uniform gauge field}\label{sec:prwave-soft}

We return to the conversion experiment and assume that the heavy sector decouples. Even at the small detuning $\Delta$, the motion of the uniform field that screens both packets can reduce their overlap. The plaquette energy has no quadratic term for uniform modes~\cite{LusBox,vanBaalF}. For link angles $sZ_i$ the electric energy scales as $g_0^2/(n^3s^2)$ and the leading magnetic energy as $n^3s^4/g_0^2$. Balancing them gives $s=g_0^{2/3}/n\simeq0.00145$ as both angle and energy scale. We quantize all $D_0=72$ real components of the three matrices. With $|Z|^2=\sum_{ib}(Z_i^b)^2$ and the same component norm for one matrix, we use
\begin{equation}
 H_{\rm soft}=s\left[-\frac12\Delta_Z+V_4+\lambda |Z|^2\right],
 \qquad V_4=\frac12\sum_{i<j}|i[Z_i,Z_j]|^2 .
 \label{eq:pw-soft}
\end{equation}
We take $\Omega$ to be the ground state in the well about the trivial holonomy, imposing a Dirichlet boundary at $|Z|=8$ in this approximation. The microscopic link Hilbert space is unrestricted.

We assume that the vacuum energy of the other modes admits a quadratic expansion in the uniform link angles. Common color invariance forces its quadratic term to have the form $s^2\sum_{ijb}c_{ij}Z_i^b Z_j^b$. Taking $Z_i=z_i t^1$ for arbitrary $z_i$ thus determines the whole term from commuting backgrounds, where the color eigenvalues shift the plane-wave momenta. For the spectra retained here, cubic symmetry of the momentum sums makes $c_{ij}$ proportional to $\delta_{ij}$. With matter index six and adjoint index five the flat-link spectrum of Sec.~\ref{sec:practical-flat} gives
\begin{equation}
 \lambda=\frac{s}{2}\left[6(\kappa_{\rm light}+\kappa_{\rm D})+5\kappa_{\rm g}\right]
 \simeq-0.02299 .
\end{equation}
For each $\kappa$ sum one third of the momentum Laplacian of the corresponding vacuum energy. Use $-\varepsilon(|k'|)$ on all antiperiodic images with $|k'|<4$ for the light sea, $-2\sqrt{1+\omega_{k'}^2}$ on the physical antiperiodic zone for the Dirac sea and $\omega_{k'}$ on the periodic zone excluding zero for both transverse polarizations together. The sums are $2.727$, less than $10^{-9}$ in magnitude, and $-9.611$, respectively. The paired levels are flat and their vacuum can follow the rotors on these backgrounds. We omit the electric cost of the dependence of the vacuum on the links.

\lead{Energy spreads of the beams}
To bound dephasing we need only a few moments of $\Omega$. Quanta of nonzero momentum are hard compared with the uniform modes. For each we keep the linear energy shift $sT_r(Z_v)$ for group velocity $v$ and color representation $r$. For the gauge wave this acts by commutation with a multiple of $Z_\ell$, annihilating the initial color wave function. Thus only $H_{\rm soft}$ contributes to the wave's energy spread. Write $K,V,R^2$ for the vacuum means of $-\Delta_Z/2,V_4,|Z|^2$. The mean screening cost $m$ and wave energy variance $\sigma_G^2$ are
\begin{equation}
 m=s\frac{D_0}{2R^2},\qquad
 \sigma_G^2=s^2\frac{2K}{R^2}-m^2.
\end{equation}
Indeed $[H_{\rm soft},Z_i^b]=-s\partial/\partial Z_i^b$. In the state $Z_i^b\Omega$ integration by parts gives the unnormalized first moment $s/2$ above the vacuum. By spatial and color symmetry the second moment is $2s^2 K/D_0$ and the squared norm is $R^2/D_0$.

For the pair put $v(x)=\nabla_x\varepsilon(|x|)$ and $v_\pm=[v(p)\pm v(h)]/2$. Suppressing representation indices, the shift divided by $s$ sends $Z_\ell$ to $Z_{v(p)}Z_\ell+Z_\ell Z_{v(h)}=\{Z_{v_+},Z_\ell\}+[Z_{v_-},Z_\ell]$. The plus sign in the sum of products comes from removing a negative-energy fermion at $h$. This contribution is even in $Z$ while $Z_\ell\Omega$ and its image under $H_{\rm soft}$ are odd. It adds to the variance without changing $m$. Let $\operatorname{Tr}$ sum traces over charged multiplets of all generations and define
\begin{equation}
 Q_4=\frac{\langle\operatorname{Tr}Z_1^4\rangle}
 {\langle\operatorname{Tr}Z_1^2\rangle},\qquad
 C_4=\frac{\langle\operatorname{Tr}([Z_1,Z_2]^\dagger[Z_1,Z_2])\rangle}
 {\langle\operatorname{Tr}Z_1^2\rangle}=\frac{2V}{R^2}.
\end{equation}
Resolve velocities parallel and perpendicular to $\ell$. The commutator and anticommutator are orthogonal in the real trace inner product. Expanding $\langle\operatorname{Tr}(Z_1+tZ_2)^4\rangle=(1+t^2)^2\langle\operatorname{Tr}Z_1^4\rangle$ to order $t^2$ fixes the transverse anticommutator term in the pair variance
\begin{equation}
 \sigma_B^2=\sigma_G^2+s^2\left[
  4Q_4 v_{+\parallel}^2+
 \frac{4Q_4-C_4}{3}|v_{+\perp}|^2+C_4|v_{-\perp}|^2\right] .
 \label{eq:pw-var}
\end{equation}

For bounds independent of a numerical vacuum solution, use the trial state $(1-|Z|^2/64)^{36}$. The variable $|Z|^2/64$ then has a beta distribution with parameters $D_0/2,73$. At radius $r$ the angular average of $V_4$ is $3\cdot5\cdot24 r^4/[2D_0(D_0+2)]$. Subtracting the minimum of $\lambda|Z|^2$ from the trial energy in units of $s$ gives $K+V\le47.18$. The uncertainty inequality $KR^2\ge D_0^2/8$ now gives $m\le4s(47.18)/D_0$ and $C_4\le16KV/D_0^2\le4(47.18/D_0)^2$. Maximizing $\sigma_G^2$ over $1/R^2$ gives $\sigma_G\le 2s(47.18)/D_0$.

For one matrix put $t_j=\operatorname{tr}_{\mathbf5}Z_i^j$. Per generation the second and fourth traces are $4t_2$ and $3t_2^2-2t_4$. Using $t_4\ge t_2^2/5$ and $t_2=|Z_i|^2/2$ gives $\operatorname{Tr} Z_i^4\le0.325\,|Z_i|^2\operatorname{Tr} Z_i^2$. Averaging $|Z_\ell|^4$ over spatial directions gives at most $|Z|^4/5$, hence $Q_4\le3(0.325)64/5$. Dropping the negative term in Eq.~\eqref{eq:pw-var} yields
\begin{equation}
 m\le0.00381,\qquad \sigma_G\le0.00191,\qquad \sigma_B\le0.00242 .
\end{equation}
We keep the unrounded bounds in calculating the loss of contrast.

\subsection{Prediction for a finite delay}\label{sec:prwave-bounds}

The interference can be reduced both by dephasing within a channel and by transitions to other channels. We bound the two effects separately, including the finite resolution of preparation and readout. In Eq.~\eqref{eq:pw-count} take $H_*=H_0+V_{\rm int}$. Within each channel $H_0$ includes the hard energies, Eq.~\eqref{eq:pw-soft} relative to its vacuum and the linear couplings to $Z$. In $V_{\rm int}$ retain first-order vertices in $g_0$ between channels of unperturbed hard energy through $0.54$. At momentum $k$ these are
\begin{enumerate}
\item the wave $G$,
\item the ordered pair $B$,
\item the pair with particle and antiparticle momenta interchanged,
\item two gauge quanta with momenta $k_1=2\pi(1,0,0)/n$ and $k_2=2q$,
\item the wave at $k_1$ and a pair with both momenta equal to $q$.
\end{enumerate}
Antiperiodicity requires an even number of fermions at this momentum. A light pair neutral under the $\mathrm{SU}(5)$ center must contain a particle in $r$ and an antiparticle in $\bar r$. We keep all physical polarizations, colors and uniform modes subject to the common singlet constraint. At $T=64$ this approximation predicts a difference of about four tenths of a percentage point between the two ordered-pair probabilities for normal polarization, conditional on successful preparation. We first bound the loss of coherence and then test the sensitivity to additional channels.

\lead{Dephasing}
We first isolate the effect of the uniform field on the interference. For $j=G,B$ set $E_G=\omega_k$, $E_B=\omega_k+\Delta$. Center each packet filter on the unfiltered mean $E_j+m$ of $H_0$ in $|j\rangle$. Use real amplitudes in $[0,1]$, unity within $d=0.012$ and zero beyond $0.018$. For example, convolve the indicator of half-width $0.015$ with four uniform densities of half-width $0.00075$. In the prediction we supply $|g\rangle,|b\rangle$ by filtering $|G\rangle,|B\rangle$ with $H_0$ and normalizing. Both already pass their tags. By the variance bound, each norm before normalization is at least $y_j=(1-\sigma_j^2/d^2)^{1/2}$. Let $u_j(t)$ denote the normalized packet evolved with $H_0$ after removing the mean phase. At first order before the common filter Eq.~\eqref{eq:pw-sinc} becomes
\begin{equation}
 2v_\epsilon\operatorname{Re}\int_0^T\!dt\,
 e^{i\Delta(t-T/2)}\langle u_B(t)|C|u_G(t)\rangle .
\end{equation}
The overlap enters at the conversion time $t$ since the two pair amplitudes subsequently evolve together. Put $d_j(t)=1-y_j+t^2\sigma_j^2/(2y_j)$. Expanding the phase to first order with remainder bounded by half the squared phase gives $\|u_j(t)-|j\rangle\|^2\le2d_j(t)$ and $|1-\langle j|u_j(t)\rangle|\le d_j(t)+t\sigma_j^2/(dy_j)$. The last term allows for the first moment removed by the filter, at most $\sigma_j^2/d$ before normalization. Expand both packets about $|j\rangle$ and apply Cauchy--Schwarz to the product of differences. The error from replacing the overlap by unity, in units of $2v_\epsilon T$, is bounded by
\begin{equation}
 \left(\sqrt{\overline d_G}+\sqrt{\overline d_B}\right)^2
 +\frac{T}{2d}\sum_{j=G,B}\frac{\sigma_j^2}{y_j},\qquad
 \overline d_j=1-y_j+\frac{T^2\sigma_j^2}{6y_j} .
 \label{eq:pw-loss}
\end{equation}

\lead{Coherence in a common vacuum}
Motion common to the wave and the pair need not dephase them. This gives a second estimate of the leading contrast before the common filter. Let $K_j$ be the two channel Hamiltonians with $E_j$ removed. Allow arbitrary dynamics common to both, retaining the well, the same screening state for the two seeds and the stated bounds on their means and widths. In the time derivative of $w(t)=e^{iK_Bt}C e^{-iK_Gt}|g\rangle$ the common terms cancel. Only $K_B C-C K_G$ matters. For the three lattice group velocities put $v_G=\nabla_k\omega_k$, $A=v(p)-v_G$, $D=v(q)-v_G$. The adjoint action on the wave leaves left and right multiplication on the pair by $sT_r(Z_A)$ and $-sT_r(Z_D)$. For unit color direction the squared generator norms are at most $.4,.6$ in the $\overline{\mathbf5},\mathbf{10}$, with fractions $1/4,3/4$ of the squared norm of $C$. Dualizing the two norms gives $|Z_A|+|Z_D|\le |Z|\max_\pm |A\pm D|$. Hence
\[
 \|\dot w\|\le l=8s\sqrt{.55}\max_\pm|A\pm D|<.004312.
\]
For the convolved packet filter $f$ centered at zero, maximizing on each polynomial piece gives $1-f(x)\le58.51|x|$. Filtering thus changes the angle of either seed by at most $\arcsin(58.51\sigma_j)$. Let $\alpha$ be their sum. On the real unit sphere the angle from $|b\rangle$ to $w(t)$ is at most $\alpha+lt$. Subtract the midpoint imaginary overlap, which integrates to zero against $\sin(\Delta u)$ for $u=t-T/2$. The leading contrast in units of $2v_\epsilon T$ is at least the time average of
\[
 \cos(\alpha+lt)\cos(\Delta u)-2\sin(l|u|/2)|\sin(\Delta u)|,
\]
which exceeds $.87$ at $T=64$. Interactions distinguishing the packets beyond the assumed velocity couplings need separate estimates.

\lead{Competing processes}
The wave can also split into two gauge quanta and the fermions can radiate. Form a symmetric matrix $M$ of upper bounds on the block norms of $V_{\rm int}$. Its nonzero entries above the diagonal, rounded up, are
\begin{equation}
 M_{12}=M_{13}=3.671\times10^{-5},\quad M_{14}=1.670\times10^{-4},\quad
 M_{25}=M_{35}=1.1421\times10^{-4}.
\end{equation}
For conversion use $\sqrt{v_o^2+v_e^2}$. For radiation take the Euclidean norm of the two transverse components of Eq.~\eqref{eq:pw-current} between positive-energy spinors at $q,p$, times $g_0\sqrt{(18/5)/(2\omega_{k_1}n^3)}$ with the larger matter Casimir. The collinear transverse vertex for $4\leftrightarrow5$ vanishes. For splitting use the plaquette vertex with incoming momenta $(x,y,z)=(k_1,k_2,-k)$,
\begin{equation}
 2\delta_{ij}\cos(z_i/2)\sin[(x-y)_l/2]+\text{cyclic in }(x,i),(y,j),(z,l).
\end{equation}
Project each index transverse to the corresponding lattice momentum and take the largest singular value from the two incoming wave polarizations to the four outgoing polarization pairs. Multiply by $g_0\sqrt{5/(8\omega_k\omega_{k_1}\omega_{k_2}n^3)}$.

Since propagation within each channel preserves norm, $W=\exp(TM)$ bounds the transition amplitudes term by term in the Dyson series. Thus $u=W_{21}-TM_{21}$ bounds corrections beyond one conversion, and $w_B=W_{22}-1$ bounds the change in amplitude for the pair to stay in its channel.

\lead{The energy selection}
The packets have $H_0$ energies below $0.504$ and $0.518$, respectively, whereas the common filter acts on $H_*$, which mixes channels. The overlaps in operator norm of these two low-energy subspaces with the spectral subspace of $H_*$ above $0.534$ are bounded by $b_G=\|M_{1\cdot}\|_2/(0.534-0.504)$ and $b_B=\|M_{2\cdot}\|_2/(0.534-0.518)$. Indeed, projecting $H_*-H_0=V_{\rm int}$ between the subspaces gives a Sylvester equation for their overlap. Its imaginary-time integral gives the reciprocal energy separation multiplying the row norm.

Within $P_B$ the compressed Hamiltonian is just $H_0$. Hence the resolved counter passes the unconverted seed, and the part discarded by $F$ must overlap the low pair subspace once more to affect the count. This costs another factor $b_B$. Using $Tv_\epsilon$ for the first-order amplitude bound and unity for the exact seed amplitude bound, the absolute error from repeated transitions and filtering is at most
\begin{equation}
 2\left[u+b_G b_B+(w_B+b_B^2)Tv_\epsilon\right].
 \label{eq:pw-err}
\end{equation}
For the inclusive counter add $2[b_B(Tv_\epsilon+u)+b_G(2b_B+w_B)]$ for the common filter to $2(u+w_BTv_\epsilon)$ for repeated transitions. If $P_>$ projects onto $H_*$ energies above $0.534$, then $\|P_> P_B e^{-iH_*T}|b\rangle\|\le b_B+w_B$. Inserting $F$ on the seed raises this bound to $2b_B+w_B$. For this estimate use the sharper denominators $0.534-0.018-m_{\max}-E_j$, where $m_{\max}=4s(47.18)/D_0$.

At $T=64$ the sinc factor in Eq.~\eqref{eq:pw-sinc} is about $0.9681$ and Eq.~\eqref{eq:pw-loss} allows a change of about $0.1038$ in either direction. Normalization caps the upper value at unity. For the odd polarization Eq.~\eqref{eq:pw-err} then widens the interval by about $0.000088$ on each side. We obtain a difference of $0.379$--$0.458$ percentage points in the resolved pair probability. The inclusive difference is $0.372$--$0.465$ percentage points for $\epsilon_o$ and $0.106$--$0.153$ for $\epsilon_e$. The latter provides a positive control.

The occupation checks also limit sensitivity to imperfect sources. The wave tag accepts channels 1 and 4, the pair tag only channel 2. For normalized packets at distances $\eta_G,\eta_B$ from the assumed states within their tags the additional uncertainty for the resolved counter is at most
\begin{equation}
 2(\eta_G+\eta_B)\left[\sqrt{W_{21}^2+W_{24}^2}+b_B\right] .
\end{equation}
The bracket bounds the amplitude to pass the detector from the entire wave tag. At $2\%$ error each the odd difference still exceeds $0.30$ percentage points. Since $H_0$ preserves the tags, first-order changes of the tagged packets multiply a vanishing zeroth-order interference amplitude. The common filter likewise has zero first variation between packet energies on its plateau.

As a check within the five channels, use the example filters $f_j(H_*)$ on $|j\rangle$ for $j=G,B$ in place of $f_j(H_0)$, then impose the tags and normalize. Write $f_j(E)=\int\widetilde f_j(t)e^{itE}dt$. The four uniform densities of half-width $h_f=0.00075$ give
\[
 \int t^2|\widetilde f_j(t)|dt
 \le \frac{2}{\pi h_f^2}\int_0^\infty\frac{\sin^4 u}{u^3}du
 =\frac{2\log 2}{\pi h_f^2}.
\]
The first-order change within the original channel vanishes. Iterating Duhamel's formula twice with the middle evolution exact bounds the change there by $\|M_{i\cdot}\|_2^2\log 2/(\pi h_f^2)$ before normalization, with $i=1,2$ respectively. Only the wave tag admits another channel. The largest eigenvalue difference of $Z_v$ is at most $\sqrt{2\operatorname{tr} Z_v^2}\le8$ for $|v|\le1$. Thus each wave can lose at most $8s$ to the linear shift. The Sylvester estimate bounds the amplitude in channel 4 by
\[
 \frac{M_{14}}{\omega_{k_1}+\omega_{k_2}-16s-E_G-m_{\max}-0.018}.
\]
Combine the errors in quadrature and divide by $y_j$ to bound the relative error $r_j$. After normalization the distance is at most $2\sin(\tfrac12\arcsin r_j)$, giving $1.87\%$ for the wave and $0.58\%$ for the pair.

\lead{Sensitivity to the channel cutoff}
Recoil could bring higher channels into the window. The $8s$ allowance also suffices per fermion since two distinct fundamental eigenvalues sum to at most $\sqrt{2\operatorname{tr}Z_v^2}$ in magnitude. Four hard quanta or three waves still exceed $0.54$. Enumerating momentum partitions at $k$ leaves one further candidate before mixing, two waves at $(1,1,0)$ and $(1,0,1)$ in units of $2\pi/n$, costing $0.5545$. The next pair, pair plus wave and two waves cost $0.591$, $0.617$ and $0.633$ before recoil.

Add this sixth channel with $M_{16}=M_{61}=1.675\times10^{-4}$ from the plaquette vertex. It passes the wave tag, so include $W_{26}^2$ under the square root and combine splitting estimates in quadrature. The resolved odd interval with $H_0$ packets becomes $0.375$--$0.462$ percentage points. With $H_*$ preparation the packet distances are bounded by $2.79\%,0.58\%$, leaving over $0.30$ points.

For a wider test keep the $H_0$ packets and all configurations through hard energy $0.65$. Besides the incident wave there are ten ordered pairs, four two-wave splits and five pairs accompanied by a wave. Construct $M$ as above, including conversion of either wave with the other a spectator. Only channel 2 passes the pair tag, since the two tagged momenta already sum to $k$. The restriction $P_B H_*P_B$ is the same pair block of $H_0$ in both truncations. Equation~\eqref{eq:pw-err} gives $0.341$--$0.496$ points.

\lead{A direct comparison}
This wider interval overstates the sensitivity to the truncation. With $F$ the step at $0.537$ convolved with the four boxes used for preparation, increasing from five to twenty configurations changes the contrast by at most $0.0032$ points for the resolved counter and $0.0047$ for the inclusive one, for either polarization. Keep packet preparation, energies and vertices fixed. Before applying $F$, paths confined to the five original channels cancel. Writing $\Delta W$ for the increase in their block of $W$, the change is bounded by
\[
 2\left[\Delta W_{21}+(Tv_\epsilon+u_5)\Delta W_{22}\right],
\]
where $u_5$ is the five-channel value of $u$.

The amplitude discarded by the filter involves energies above its plateau. Each packet must make a transition to reach those energies. To count these transitions write $c_F=0.534$, $U_T=e^{-iTH_*}$ and $\rho_i=\|M_{i\cdot}\|_2$. Use $b_i=\rho_i/(c_F-E_i-m_{\max}-0.018)$ for $i=G,B$. Between $H_0$ energies $x,y<c_F$, insert $V_{\rm int}$ on both sides of $(1-F)U_T$ and divide its spectral integrand at energy $z$ by $(z-x)(z-y)$. This identity follows from $V_{\rm int}=H_*-H_0$. Represent each denominator by a Laplace integral. For the sum $r$ of the two integration times the middle function is
\[
 \Phi_r(z)=e^{-r(z-c_F)}[1-F(z)]e^{-iTz}.
\]
For $j=1,2,3$ the $j$th derivative of $\Phi_r(H_0+\alpha V_{\rm int})$ in $\alpha$ has norm at most $K_j\|M\|^j$, where, for $h'=2h_f$,
\[
 K_j=\sum_{l=0}^j \binom{j}{l}T^{j-l}L_l,\qquad
 L_0=1,\quad L_1=\frac{2}{3h'},\quad L_3=\frac{2}{h'^3},\quad L_2=\sqrt{L_1L_3}.
\]
For $r>0$ the Fourier transform of the damped step, measured from $c_F$, is $\widetilde f(r+it)^4/(r+it)$ with $\widetilde f$ the Laplace transform of the uniform density $f$ on $[0,h']$. Using $|t/(r+it)|\le1$, Parseval bounds the absolute Fourier moments of orders one and three, with measure $dt/(2\pi)$, by the squared norms of $f*f$ and its derivative. Exponential damping decreases both by integration by parts. Use Cauchy--Schwarz for order two, contractivity for order zero and Duhamel's formula for the derivatives.

Every vertex reverses parity of the nonuniform gluon number. Between the two packets only the linear term survives through second order in the middle function. Thus the discarded amplitude is bounded by $b_G b_B(P_F+R_F)$, where
\[
 P_F=\frac{K_1(M^3)_{21}}{\rho_G\rho_B},\qquad
 R_F=K_3\|M\|^3/6.
\]
For the norm reaching the counter from packet $i$ after applying $(1-F)U_T$, use bounds $a_i$. For the resolved counter replace the outgoing denominator by $c_F-0.518$. For the inclusive counter keep just the incoming denominator and expand to the first allowed parity. This gives, respectively,
\begin{align*}
 (a_G,a_B)&=\frac{\rho_B}{c_F-0.518}\left(b_G(P_F+R_F),b_B\right),\\
 (a_G,a_B)&=\left(b_G\left[\frac{M_{21}}{\rho_G}+\frac{K_2\|M\|^2}{2}\right],
 b_B(K_1\rho_B+R_F)\right).
\end{align*}
Separating the freely evolved seed from the remainder of norm at most $w_B$ bounds the filter error in the contrast by
\[
 2\left[b_G b_B(P_F+R_F)+w_B a_G+(Tv_\epsilon+u+a_G)a_B\right].
\]
For the change between truncations take the difference of the $b_G b_B P_F$ terms since the common paths cancel, and sum the remaining errors. For twenty configurations with this filter the resolved odd interval is $0.384$--$0.453$ points. The inclusive odd and even intervals are $0.383$--$0.454$ and $0.115$--$0.143$ points.

\lead{Matching the pair counter}
We can now identify the terms in the microscopic prescription that determine the leading interference. We evaluate the conversion vertex at zero uniform field, omitting terms of order $g_0 s$ in this vertex. Use the same Coulomb frame at both ends and keep the linear couplings to the uniform modes. With the nonuniform interaction switched off, propagation conserves the tagged occupations. A first-order change in either prepared packet stays within its tag and gives zero interference. A variation of the resolved counter acts within $P_B$ and annihilates the wave. Between the unperturbed packets the divided difference of $F$ vanishes, since both lie on its unit plateau. Only one insertion of the Hamiltonian between the tags remains. At the momenta of Eq.~\eqref{eq:pw-mom} the ordinary hopping gives Eq.~\eqref{eq:pw-v} independently of $X$ at flat links.

At second order, fixing bare occupations can raise the measured energy by excluding vacuum fluctuations. For each virtual transition of energy $E_\alpha$ and amplitude $g_0{\cal V}_\alpha$ changing either occupation, count $g_0^2|{\cal V}_\alpha|^2/E_\alpha^j$ once, even if both occupations change. Powers $j=1,2$ give the leading energy cost and lost probability. Use Eq.~\eqref{eq:pw-current} with the full hopping column on $\mathrm L$, all nonzero transverse waves normalized by $(2\omega n^3)^{-1/2}$ and color sum $24\times6=144$. For the pair tag, light and Dirac partners contribute $3.285,17.018$ to the energy in units of $g_0^2$. After projecting out these partners, assigning zero partner energy to the remaining squared norm adds at most $0.0023$ in these units. Including this allowance gives an estimated vacuum energy cost of $.00203055$ for the pair tag. Even adding $0.00205$ to $E_B+m+0.018$ leaves the upper edge below $0.5163$, within the counter cut. Only the restricted Hamiltonian pays this cost. The cut thus admits the matched pair band at this order. The edge estimate leaves the microscopic weight in that band undetermined. With the same allowance for the remaining bands, the estimated vacuum losses are $.00070755$ for the pair tag and $.00079509$ for the wave tag.

\lead{Sensitivity to matching}
We now test how the predicted count depends on the description of the sources and of high-energy states. We keep the tree-level conversion vertex, phases and filters. The pole parameters, energy shifts and tag efficiencies below are inputs to a model of the singlet dynamics. We give both their values and the weak-coupling estimates motivating them.

The filled sea shifts the wave frequency and changes the strength with which a link excites the wave. Put $w=\omega_k$. For each polarization write the matter correction to the dispersion relation at frequency $z$ as $g_0^2[c-z^2\mathcal R(z^2)]$. Here $c$ is the full static curvature. We separate the two low pair orderings from the remaining dynamic response $\mathcal R$ since we will propagate them explicitly. Start with the aligned sea at fixed $Y_y=(0,0,0,0,1)$ and use the generator $\operatorname{diag}(1,-1,0,0,0)/2$, which leaves $Y_y$ invariant. Vary the link angles about zero by the wave $\epsilon_i e^{ik\cdot(x+\mathbf e_i/2)}$ times this generator. Write $J$ for the variation of Eq.~\eqref{eq:pr-h} and $J^{(2)}$ for the mixed variation with the conjugate wave. Differentiate all factors, including the matrix sign. For an occupied state $a$ at crystal momentum $p'$ and an empty state $b$ at $p'+k$, let $E_{ba}$ be their positive energy difference. The aligned inputs are
\[
 c=\frac{1}{2n^3}\sum_{p',a}\left[J^{(2)}_{aa}
      -\sum_b\frac{2|J_{ba}|^2}{E_{ba}}\right],\qquad
 \mathcal R_{\rm al}(x)=\frac{1}{2n^3}
 \sum_{p',a,b\,:\,E_{ba}>.54}
 \frac{2|J_{ba}|^2}{E_{ba}(E_{ba}^2-x)} .
\]
Sum all antiperiodic momenta, bands and generations. The factor $1/2$ removes Nambu doubling. The denominators $E_{ba}\pm z$ of the two time orderings give the displayed response after subtracting its static value, using equal summed weights for the two signs of $k$ in this aligned calculation.

\lead{Motion of the pairing field}
To estimate the correction to the dynamic response we let a virtual pair propagate while the eight rotors of a single cube change orientation. We use the same local calculation in every cube, neglecting correlations between cubes. Put $\nu_0=2\Lambda$. Let $u_y$ be the derivative of the interpolated orientation $Y_y$ in the same link wave, now at disordered $X$. We calculate the local response with on-site pairing, then scale it by $.34$ to model the reduction by hopping, within the range of Eq.~\eqref{eq:pro-metric}. Average over the 256 primed sites and three cyclic path orders. In a basis following the vacuum we model the matrix element driving a virtual pair by $-H_{\rm pair}\psi u_y$, as obtained by differentiating the vacuum eigenvalue equation. After static subtraction the two time orderings give
\begin{align*}
 \mathcal R_{\rm cell}(z^2)&=
 16\left\langle\psi u_y,
 \big[(H_{\rm pair}-z)^{-1}+(H_{\rm pair}+z)^{-1}\big]\psi u_y\right\rangle,\\
 H_{\rm pair}&=\nu_0+V_{\rm cell}-E_0+2\sum_{c=1}^8(1-\mathcal K_c).
\end{align*}
Here the inner product includes uniform sphere integration. The factor 16 counts four primed sites per gauge site and the on-site metric four. The operator $\mathcal K_c$ averages a uniform replacement at corner $c$, rotating the tangent along with $Y_y$ as in Sec.~\ref{sec:prrotor-screen}. Use three equal subdivisions per change of a face pole. The wave function $\psi$ and energy $E_0$ describe the normalized ground state of $V_{\rm cell}+2\sum_c(1-P_c)$ with $P_c$ the uniform average alone.

For this cell estimate take the electric cost $V_{\rm cell}=.34(2g_0^2)\sum_{y,\nu}|\partial_\nu Y_y(0)|^2$, summed over all real link and color components $\nu$. Average over the path orders and condition on bins of $\operatorname{tr}(G_X^{-1})$ for the real Gram matrix $G_X$ of the eight orientations. Use bin edges
\[
 \begin{gathered}
 16,21,26,32,40,50,64,80,100,128,160,200,\\
 256,360,512,768,1024,1536,2048,4096,8192,16384 .
 \end{gathered}
\]
Diagonalize the scalar Hamiltonian in normalized bin indicators. For a scalar function $f$ the replacement energy is $8\,\mathbb E|f(X')-f(X)|^2$ for a single uniform replacement at a uniformly chosen corner. For the bin averages use the importance sampling of Sec.~\ref{sec:prrotor-screen}, averaging also over common rotations of the orientations in $\mathbb R^{10}$. In each of four independent batches take $32768$ angular draws with one random site and corner replacement per draw for the bin averages and the zero-replacement term.

Expand each inverse in $2\sum_c\mathcal K_c$ as in Eq.~\eqref{eq:pro-resolvent}. At length $j$ take the real inner product of the transported initial tangent with the final one. For successive configurations $X_0,\ldots,X_j$ multiply it by
\[
 16^j\psi(X_0)\psi(X_j)
 \prod_{l=0}^j[16+\nu_0+V_{\rm cell}(X_l)-E_0\pm z]^{-1}.
\]
For $j\ge1$ use $4096$ paths per batch, sampling $j$ with probability $(1-r)r^{j-1}$, $r=16/(16+\nu_0-w)$. Divide by this probability and the mean importance density of the two ends. Differentiate the denominators at fixed sampling law to obtain the slope.

Define $R_0=\mathcal R(w^2)$ and $R_1=\partial_x[x\mathcal R(x)]_{x=w^2}$ for each contribution. Writing $m_Y=16\|\psi u_y\|^2$ for the equal-time weight, we find
\[
\begin{array}{c|rrr|rrr}
 &c&R_{0,\rm al}&R_{1,\rm al}&m_Y&R_{0,\rm cell}&R_{1,\rm cell}\\ \hline
 o&.454847&2.952007&3.058195&14.6700&3.04156&3.05591\\
 e&.437122&2.948805&3.060029&14.9021&3.09737&3.11173
\end{array}
\]
Standard errors over the four batches are about $.08$ for $m_Y$ and $.08,.05$ for either cell moment in odd, even order. The extra digits specify the numerical model. The errors quantify sampling alone. Use
\[
 \mathcal R(x)=\mathcal R_{\rm al}(x)+3\left[
 \frac{2\nu_0\,\Delta m}{\nu_0^2-x}+.34\,\mathcal R_{\rm cell}(x)\right].
\]
The factor three sums generations. For the hopping contribution, restrict both legs of the aligned sum to the bands sensitive to $Y$ and sum $|J_{ba}|^2/(2n^3 \nu_0^2)$ per generation. We replace the resulting metric $(1.122,1.119)$ by a common $1.10$ for disordered orientations, so $\Delta m=(-.022,-.019)$. This replacement and the factor $.34$ are model inputs. We neglect mixing of the two polarizations in this correction. Matching a single pole of frequency $\nu$ and coupling $B_\nu$ to the two totals requires
\[
 R_0=\frac{|B_\nu|^2}{g_0^2\nu^2(\nu^2-w^2)},\qquad
 R_1=\frac{|B_\nu|^2}{g_0^2(\nu^2-w^2)^2}.
\]
Thus $\nu=w\sqrt{R_1/(R_1-R_0)}$. Taking positive couplings gives $(\nu,B_\nu)=(3.4249,.28475),(3.3706,.27707)$ in odd, even order.

\lead{Energy shifts and tag losses}
A valence fermion can radiate a transverse wave and can block a transition out of the sea. Treat the two legs separately, using the positive-energy particle at $p$ and the hole at $h$ with the energy signs interchanged. For a leg of energy $E$, sum over nonzero transfers $Q$, both transverse polarizations and intermediate light and Dirac states of energies $\pm E'$ at momentum shifted by $Q$. For emission into an empty state and blocking of a transition from a filled state, respectively, divide the squared current by $E-\omega_Q-E'$ and $E+\omega_Q+E'$. Use the full hopping column on $\mathrm L$ with factor $1/(2n^3\omega_Q)$ in the squared vertex. In units of $g_0^2$ times the Casimir the two legs together give $-.113191,+.070502$ in energy. Squaring the denominators gives weights $.103262$ for emission and $.024567$ for blocking. Both reduce the one-fermion pole residues, giving a total loss of $.127829$.

Contracting the quadratic hopping term with the transverse vacuum covariance adds $-.037480$. Coulomb exchange adds $.017372$, summing the expectation of the difference of positive- and negative-energy projectors at the shifted momentum in the incoming spinor with weight $1/(2n^3\omega_Q^2)$. With the seed's mean Casimir $(12+3\cdot18)/20=3.3$ the pair energy shift is $-.00002072$. Fixing the occupations excludes emission. A sea transition blocked by the particle or hole was already excluded by the vacuum tag. Thus the extra energy cost above the vacuum penalty is $.00033(.113191-.070502)\simeq.00001409$, giving a total offset $.002045$.

The same subtraction enters the probability to fail the tag. For example, a virtual transition into the particle's orbital spoils the vacuum tag but is forbidden once that orbital is occupied. Treating the legs separately, we therefore add $.00033(.103262-.024567)\simeq.00002597$ to the vacuum loss $.00070755$, giving a pair efficiency of $.99926648$. For the sensitivity test below we use the larger pole loss $.00004218$ as a phenomenological input. We thus take wave and pair efficiencies $.99920491$ and $.99925026$, respectively.

For the pure gauge shifts $\delta=(\delta_o,\delta_e)$ use the on-shell correction from nonuniform modes in Coulomb gauge. In units of $g_0^2/w$ we obtain
\[
 \frac{w\delta_j}{g_0^2}\simeq
 \begin{cases}
 -.354313+.173043+.290447-.180989 & (j=o),\\
 -.354818+.173043+.290964-.181110 & (j=e).
 \end{cases}
\]
For the first term expand the magnetic energy to fourth order in the gauge coordinates. Strip off $g_0^2$ and contract two fields with covariance $P_Q/(2\omega_Q)$ over nonzero modes, where $P_Q$ projects transverse to $\widehat Q$. Take the coefficient of the squared external coordinate for a real unit-normalized wave. The next two terms come from the link kinetic energy and the longitudinal electric field fixed by Gauss's law. With $t_i=\epsilon_i\cos[(k_i+Q_i)/2]$ they are the two sums
\[
 \frac5{n^3}\sum_{Q\ne0}\frac{\omega_Q+w^2/\omega_Q}{2}
 \left[\frac{\sum_i\epsilon_i^2(P_Q)_{ii}}{24}
 +\frac{t^TP_Qt}{2\omega_{k+Q}^2}\right].
\]
Omit zero denominators. For the final term sum the squared transverse plaquette vertex given above, before its normalization factor, over ordered nonzero momenta $Q,k-Q$ and outgoing polarizations with weight $-5\nu/[8n^3\omega_Q\omega_{k-Q}(\nu^2-w^2)]$, $\nu=\omega_Q+\omega_{k-Q}$. The shifts are $(-.000015003,-.000015026)$.

\lead{Evolution with the matched sources}
We use coupled oscillators for the hard modes since the virtual excitations also change the source strengths. In their squared-frequency matrix $D$ couple both pair orderings of shifted frequency $\nu_B=E_B-.00002072$ and the two lowest two-wave splits (channels 4 and 6 above) to the incident wave. For each frequency $\nu$ take the row $D_{\nu G}=B_\nu$ equal to $2\sqrt{w\nu}$ times the corresponding vertex. Resolve each pair vertex of Eq.~\eqref{eq:pw-v} into $\overline{\mathbf5},\mathbf{10}$ with weights $1/2,\sqrt3/2$ and keep the two combinations of each split reached from the incident polarizations. Include the two heavier poles with the rows fitted above, each coupling to its own polarization. Set $D_{\nu\nu}=\nu^2 I$, $D_{G\nu}=B_\nu^\dagger$ and all other off-diagonal blocks to zero. To preserve the static matter and on-shell gauge contributions use
\[
 D_{GG}=\operatorname{diag}\big[(w+\delta)^2+g_0^2 c\big]
 +\sum_{\rm matter}\frac{B_\nu^\dagger B_\nu}{\nu^2}
 +\sum_{\rm splits}\frac{B_\nu^\dagger B_\nu}{\nu^2-w^2},
\]
where matter includes the explicit pairs and both poles.

Approximate $\Omega$ variationally on $|Z|\le8$ in the span of $(1-|Z|^2/64)e^{-0.84|Z|^2} V_4^i|Z|^{2j}$, $0\le i\le2$, $0\le j\le4$. For factors $f$ multiplying $\Omega$ use the kinetic form $s\langle\nabla f^\dagger\nabla f\rangle_\Omega/2$. This expression for the excitation energy is exact for the true soft ground state. Using the variational density keeps the trial vacuum stationary and further approximates the soft dynamics. Take all products of up to three $T_r(Z_i)$ including the identity for pairs, and nested commutators starting at degree one for the adjoint channels. Keep terms even in $Z_{\epsilon_o}$ and orthonormalize. Angular integrals follow by Wick contraction of independent standard Gaussians divided by the Gaussian radial moment of the same degree. This gives 22 states per pair representation and seven per adjoint channel, 144 states in all.

Include the linear couplings of Sec.~\ref{sec:prwave-soft} for the incident wave and both pair orderings. Add $\sqrt D$ on the common adjoint space, using $T_r^b/\sqrt{\operatorname{tr}[(T_r^b)^2]}$ to embed color $b$ in each pair representation. Retain $\nu_B$ on the orthogonal complement in each pair sector. Neglect bremsstrahlung and recoil on secondary waves and poles. Denote the resulting Hamiltonian by $H_*$. For unit coordinates $e_G$ in the chosen polarization and $e_{B,r}$ in the selected pair ordering, use the source columns
\[
 s_G=\sqrt w\,D^{-1/4}e_G,\qquad
 s_B=\sqrt{\nu_B}\,D^{-1/4}
 \left(\tfrac12 e_{B,\overline{\mathbf5}}+\tfrac{\sqrt3}{2}e_{B,\mathbf{10}}\right).
\]
The square roots give unit strength for uncoupled oscillators at the reference frequencies $w,\nu_B$. Embed both columns with the normalized soft factor $Z_\ell\Omega$.

Apply the convolved packet filters $f_j(H_*)$ centered at $.480947,.494682$ for $j=G,B$, respectively. In the retained space model the compressed tags $A_j$ by the corresponding channel projectors times their efficiencies. The wave tag accepts both incident polarizations and the two-wave splits. The pair tag accepts only the selected ordering. For $x_j=f_j(H_*)s_j$ use
\[
 c_j=\langle x_j|A_j|x_j\rangle,\qquad
 \frac{F(H_*)A_j x_j}{\sqrt{c_j}}
\]
for the source power after the tag and the filtered part of the normalized packet, respectively. Here $F$ is the smooth common filter above. This assumes that it removes the high-energy component of the tagged packet. Count with $A_B$, restricting it for the resolved counter to energies through $.518$ of the ordered-pair block with the offset added. Its seed mean is $.49671$ and its highest level $.50389$. All 44 retained levels pass, so the two counters agree in this basis at the stated cut.

At $64a$ the odd and even contrasts conditional on preparation are $.433$ and $.134$ percentage points, unchanged to this precision on increasing the polynomial degree to four. At fixed dynamics the conditional contrast scales as the pair efficiency to the power $3/2$, with one factor from readout and a square root from the normalized seed. Using the occupation estimate $.99926648$ instead raises the odd contrast by only $.000011$ percentage points. Reversing the chirality of the light vertex reverses only the odd signal. Removing conversion eliminates both. Refitting the poles separately in the four batches gives $.43330$--$.43334$ odd points. Placing the entire cell weight $m_Y$ at the pair threshold, $\mathcal R_{\rm cell}(x)=2\nu_0 m_Y/(\nu_0^2-x)$, or at infinite energy, $\mathcal R_{\rm cell}=0$, gives $.43273$ and $.43358$ points, respectively.

The earlier intervals apply within the specified channel Hamiltonians. The numerical evolution tests sensitivity to matching with the lattice vertex supplied. Neither calculation bounds coherent errors of microscopic sources and tags or excludes further resonances. The delay excludes preparation and readout.

\lead{Preparation probability}
Counting per supplied vacuum requires the absolute source strengths. Cap $|y|$ at eight for $y=Z_\ell$, leaving the trial well unchanged. Normalize the transverse coordinate $z$ to unit bare vacuum variance per color, cap the modulus of $y\cdot z$ at $4|y|$ and divide by 32. Divide the density in Eq.~\eqref{eq:pw-source} by $8\sqrt{360}$. Indeed each color weight multiplies a sum of six transfers (two spins and three generations) of norm at most $\sqrt{12}$ by angular momentum addition. The fifteen weights have squared sum $2|y|^2$. Both sources are then contractions.

At fixed $y$ we treat $y\cdot z/|y|$ as a circular complex Gaussian with matched variance $v=\|s_G\|^2\simeq.999704$ for odd polarization. We retain the part of the capped coordinate linear in the oscillators. This projection multiplies $s_G$ by $d=1-e^{-t^2}+\sqrt\pi\,t\,\operatorname{erfc}(t)/2$, $t=4/\sqrt v$. Using unrounded matching parameters, the packet filters and tags give $c_G=.99819852$, $c_B=.99924881$ for the original columns, each including one factor of the tag efficiency. We now include the projection factor $d$ for the wave, the density overlap $\rho$ for the pair and the common screening norm $R^2/3$, with \mbox{$R^2=\langle|Z|^2\rangle=22.66757$}. With the source denominators above we obtain
\[
 p_G=\frac{R^2d^2 c_G}{3\cdot32^2}\simeq.00736547,\qquad
 p_B=\frac{6|\rho|^2 R^2 c_B}{3\cdot64\cdot360}\simeq.00183877 .
\]
The balanced superposition succeeds with probability $2/(p_G^{-1}+p_B^{-1})\simeq.00294286$, about once in 340 attempts.

For the conditional contrast of Eq.~\eqref{eq:pw-count} collect equal numbers of successful preparations for the two signs. The odd pair probabilities are $.497084$ and $.501417$ for the plus and minus signs, respectively. Resolving their difference of $.43332$ percentage points requires about $1.33\times10^6$ such preparations in total for five binomial standard errors, or $4.52\times10^8$ supplied vacua on average. Alternatively, divide the supplied vacua equally between the signs and count a failed preparation as zero. The pair probabilities per supply are then $.00146285$ and $.00147560$ for the plus and minus signs, a difference of $.001275$ percentage points. This measurement requires $9.02\times10^8$ supplies. In either case the variance of the difference for $N$ trials in total is $2\sum_{\pm}r_\pm(1-r_\pm)/N$ with $r_\pm$ the pair probabilities per trial in that convention. A subsequent failure of the common filter always counts as zero. These estimates assume the matched dynamics and tag efficiencies, ideal filters and a supply of vacua.

\lead{Changing the lattice spacing}
To isolate the effect of the lattice spacing, we take the ratio of the changes in the two polarization contrasts between zero delay and the measurement time. We return to the five-channel approximation with tree-level matching. With a single common filter the overlap of uniform gauge fields cancels in this ratio to first order in the vertices between channels. The intervals below estimate the effects of repeated transitions in this model. Statistical errors in the separate counting experiment above play no role here.

Keep the box size and Fourier labels fixed. Set the clock by the tree-level energy of a two-gluon singlet at opposite first axial momenta. After computing velocities in lattice units multiply all energies and vertices by $\sin(\pi/32)/\sin(\pi/n)$ to express them in units of $1/a_{32}$, where $a_{32}=L/32$. Fix the coupling independently by the magnitude of the singlet exchange in Eq.~\eqref{eq:prec-exchange}. Use a $\mathbf{10}$ and a $\overline{\mathbf{10}}$ of different generations at opposite momenta, scattering the particle from $(1,1,1)$ to $(-1,1,1)$ in units of $\pi/L$. Hold the magnitude at its tree-level value $3.78436\times10^{-7}/a_{32}$ on the $32^3$ lattice. For the continuum column replace $\sin(\pi/n)$ by $\pi/n$ and use continuum dispersion and vertices.

For this separate measurement replace $|g\rangle,|b\rangle$ in Eq.~\eqref{eq:pw-count} by the normalized $|G\rangle,|B\rangle$ of Sec.~\ref{sec:prwave-detector}, omitting the separate packet filters. Apply a single amplitude filter $F=f(H_*)$ to the superposition. Take $f(E)=\Pr(\sum_{i=1}^4 U_i>E-.508)$ for independent $U_i$ uniform on $[0,w/4]$, $w=.032$. Count $P_B$, assigning zero to a failed filter. Keep the phases of Sec.~\ref{sec:prwave-current} at their $n=32$, $T=64$ values. The filter can itself mix the two states. To isolate the change during propagation subtract the zero-delay contrast at the same phase, defining $D_j={\cal A}_j(T)-{\cal A}_j(0)$ for $j=o,e$. At the fixed reference delay $T=64a_{32}$ we find
\[
\begin{array}{c|ccccc}
 n&32&48&64&128&\text{continuum}\\ \hline
 g\ \text{(tree level)}&.01000000&.00999335&.00999102&.00998877&.00998801\\
 v_e/v_o&.308914&.317004&.319827&.322545&.323450\\
 D_e/D_o&[.3082,.3096]&[.3163,.3177]&[.3191,.3205]&[.3218,.3233]&[.3227,.3242]
\end{array}
\]
The four lattice intervals are disjoint. Only the finest overlaps the continuum result on the same torus. The intervals include repeated transitions in five channels. They omit radiative matching, higher channels and errors in describing the microscopic vacuum.

Integrate the expectation of $i[V_{\rm int},P_B]$ from zero to $T$ in each filtered state without renormalizing. Subtract the result for the plus sign from that for the minus sign. Write $D_j=2Tv_j(Q+e_j)$. To first order we keep $V_{\rm int}$ only in the commutator. This gives the same $Q$ for both polarizations since $H_0$ acts identically on the two wave polarizations and both vertices have the same color isometry $C$. For unfiltered means $\mu_i$ of $H_0$ put $w_i(t)=e^{-it(H_0-\mu_i)} f(H_0)|i\rangle$, $i=G,B$. With reference detuning $\Delta_{32}$,
\[
 Q=\frac1T\operatorname{Re}\int_0^T e^{i\Delta t-i\Delta_{32}T/2}
 \langle w_B(t)|C|w_G(t)\rangle\,dt .
\]
Without the energy spreads this factor would be
$\operatorname{sinc}(\Delta T/2)\cos[(\Delta-\Delta_{32})T/2]>.963$.

In the matched units the estimates of Sec.~\ref{sec:prwave-soft} give mean energies $\mu_G,\mu_B$ below $.4841,.4988$ and widths $\sigma_G,\sigma_B$ below $.00191,.00245$, respectively. We recompute the three curvature sums there at each spacing. The integrals of the momentum Laplacians vanish by periodicity. After division by $n$ only their $1/|k^\prime|$ singularities contribute in the continuum limit. In units of the momentum spacing define the sum minus integral for a grid offset $\alpha$ by
\[
 \mathcal E(\alpha)=\int_0^\infty \frac{dt}{\sqrt t}
 \left[\sum_{j\in\mathbb Z^3,\,j+\alpha\ne0}
 e^{-\pi t|j+\alpha|^2}-t^{-3/2}\right].
\]
This follows by representing $1/|j+\alpha|$ by a Gaussian integral. For $t<1$ apply Poisson summation to the full sum, cancel its zero Fourier mode and subtract one if $\alpha=0$. Since $\nabla^2|k^\prime|=2/|k^\prime|$, the limits of $\kappa/n$ for the light sea, Dirac sea and gauge field are $-\mathcal E((1,1,1)/2)/(3\pi)\simeq.085088$, zero and $\mathcal E(0)/(3\pi)\simeq-.301047$, respectively.

The same trial state gives $K+V<47.18$ throughout. For $i=G,B$ put $L_i=\sup_{E>.508}(1-f(E))/(E-\mu_i)^2$. On eight equal intervals of the taper take the numerator at the right endpoint and denominator at the left, giving $L_G<503$, $L_B<1260$. After removing the mean phase, the overlap of a filtered beam with its initial state differs from one by at most $\beta_i(t)=\sigma_i^2(t^2/2+L_i)$ by spectral integration. Its distance from that state is at most $\sqrt{2\beta_i(t)}$. Expanding the two-beam overlap therefore costs at most $2(\beta_G+\beta_B)$. Averaging over time gives $Q>.93$.

To bound $e_j$, split the wave and two-gluon channels in the five-channel matrix $M$ by reflection parity. Write $G^{(j)}$ for the wave of polarization $j$. The conversion entries for either ordered pair are $v_o,v_e$. Use the two column norms of the transverse splitting vertex separately since their images are orthogonal. Let $J$ equal this seven-block matrix on row and column $B$ and vanish elsewhere, and put $r_i=\|M_{i\cdot}\|_2$. A blockwise bound on the change of $e^{-itH_*}f(H_*)$ from its value at $V_{\rm int}=0$ is
\[
 R(t)=k^{(1)}(t)M+k^{(2)}(t) M^2+k^{(3)}(t)\|M\|rr^T,\qquad
 k^{(j)}(t)=\frac{1}{j!}\sum_{l=0}^j\binom{j}{l}t^{j-l}a_l,
\]
where $(a_0,a_1,a_2,a_3)=(1,8/(3w),64\log2/(\pi w^2),(8/w)^3/4)$. Here $a_0$ bounds $f$ and $a_l$ for $l=1,2,3$ are its absolute Fourier moments, obtained from the Fourier transform of $f'$ by integrating $|t|^{l-1}\operatorname{sinc}^4(wt/8)$ with measure $dt/(2\pi)$. Expand the evolution and filter by Duhamel's formula through two insertions. For their product keep all terms of total order at most two. In the third-order remainder keep the full evolution on an interior interval, leaving a row norm at each end. Inserting the changes on each side of the commutator gives
\[
 |e_j|\le\frac1{Tv_j}\int_0^T(JR+RJ+RJR)_{B,G^{(j)}}\,dt
 \ \le\ \begin{cases}.00093&j=o,\\ .00102&j=e.\end{cases}
\]
The integrand is a polynomial of degree six. Multiplying $v_e/v_o$ by $(.93\pm.00102)/(.93\mp.00093)$ gives the last row after outward rounding.

\subsection{Propagation at the wavelength of the experiment}\label{sec:prwave-propagation}

An accurate plane-wave vertex can coexist with appreciable distortion of a pulse. We test propagation by disturbing the incident wave in a slab and counting fermions in a distant plane. Here we superpose the unfiltered $|G\rangle,|B\rangle$ with polarization $\epsilon_o$ for the wave. We compute the response to first order in $g_0$, neglecting motion of the uniform modes during the delay. We retain all intermediate frequencies since the conversion filter would itself introduce spatial tails. This tests a particular matrix element of the retarded commutator at finite spatial resolution. It gives no operator norm bound on signal propagation.

\lead{Source and receiver}
A phase change localized along $x$ mixes the wave with modes $Q=(Q_x,2\pi/n,2\pi/n)$ of the same polarization. We approximate the number operator for a gauge packet by restricting its coordinate and momentum profiles to the same slab. This keeps the impulse local in $x$ at the price of a small creation amplitude. Set $Q_x=2\pi j/n$ with integer $-n/2\le j<n/2$. In the slab $|x|<3n/8$ choose
\begin{equation}
 f(x)\propto e^{2\pi i x/n}\cos^2(4\pi x/3n),\qquad
 w(x)=[\omega(-i\partial_x)f](x) .
\end{equation}
Set both profiles to zero outside the slab. To compute $w$, first extend $f$ by zero, multiply its Fourier coefficients by $\omega_Q$ in the full box, then transform back and restrict to the slab. Use unitary transforms with forward phase $e^{-iQ_x x}$. Let $A_o^b,\mathcal E_o^b$ be the canonical coordinate and conjugate momentum in this polarization, with link angle $g_0 A$ and electric field $E=\mathcal E/g_0$ to leading order. At time zero apply $\exp(-i\eta S)$ with impulse strength $\eta$, where
\begin{equation}
 S=\sum_b \mathcal B^{b\dagger}\mathcal B^b,\qquad
 \mathcal B^b=\sum_{Q_x}\left[w_{Q_x}^* A_o^b(Q)+i f_{Q_x}^*\mathcal E_o^b(Q)\right] .
\end{equation}
For a gauge-invariant definition transport colors within the slab to its center, symmetrizing paths under $y\leftrightarrow z$. Use link midpoints for the electric field and symmetrize products of transport and electric field. For the clover field strength take the traceless part of $\sum_p (U_p-U_p^\dagger)/(8i g_0)$ over the four $yz$ plaquettes based at the site and oriented alike, with positive normal along $x$. To recover $A_o$ divide its Fourier component by the linear multiplier $-2i\sqrt{2}\sin(\pi/n)\cos^2(\pi/n)$, independent of $Q_x$. Normalize by $\sum_{Q_x}(|r_Q|^2-|d_Q|^2)=1$, where the coefficients of annihilation at $Q$ and creation at $-Q$ in $\mathcal B^b$ are
\begin{equation}
 r_Q=\frac{w_{Q_x}^*+\omega_Q f_{Q_x}^*}{\sqrt{2\omega_Q}},\qquad
 d_Q=\frac{w_{Q_x}^*-\omega_Q f_{Q_x}^*}{\sqrt{2\omega_Q}} .
\end{equation}
Without the final restriction of $w$ we would have $d_Q=0$, so $S$ would count quanta in the chosen packet at this order. With the restriction we find $\sum_{Q_x}|d_Q|^2=0.000128$ at $n=32$.

At $x=n/2$ measure the occupation $N$ of the normalized plane orbital of transverse momentum $(\pi/n,\pi/n)$. Transport within the plane, average counts for paths related by reflection and sum over $\mathrm L,\mathrm R$, spins and charged multiplets.

\lead{Arrival time and waveform}
To resolve both the phase and magnitude of the response, take the slope at $\eta=0$ of $\langle N(T)\rangle_- - \langle N(T)\rangle_+$ for the two seed signs. It equals $-(2/n)\operatorname{Re}[e^{-i\phi}\chi_n(T)]$, where $\chi_n(T)=i n\langle B|[S,N(T)]|G\rangle$. Thus $\phi=0,\pi/2$ give both quadratures. The factor $n$ converts occupation of one plane to density per unit $x/n$ at fixed $L$. The impulse changes the gauge coordinate on the incident wave by
\begin{equation}
 \delta A_Q(t)=\frac{-i r_k}{\sqrt{2\omega_Q}}
       \left(r_Q^*e^{-i\omega_Q t}-d_Q^*e^{i\omega_Q t}\right)
\end{equation}
per unit $\eta$. Only the leg starting at $h$ can respond. Disturbing the other leg would leave $h$ outside the transverse momentum selected by $N$. The direct variation of the receiver's gauge transport vanishes since its orbital factor with the odd wave changes sign under $y\leftrightarrow z$.

Localizing the disturbance in $x$ takes some intermediate momenta outside the pure $\mathrm L$ region. We must therefore include the massive branch even though the incident fermion is light. For each $Q$ use Eq.~\eqref{eq:pw-current} between $h$ and $h+Q$ with $k$ replaced by $Q$ and $H_{\mathrm L}$ by the full residual hopping $D$ of Eq.~\eqref{eq:pr-h}. Evaluate all eight corners in the same basis of sites and attached primed positions, reducing momenta to the physical zone. Contract with $\epsilon_o$ to obtain $J_o^D$. Embed $u_\pm$ in the $\mathrm L$ slots. From the vertex propagate with the identity-link one-particle Hamiltonian $H_f$ at $h+Q$. Only the $(\mathrm B,\mathrm R)$ block of Eq.~\eqref{eq:pr-mass} and, for $|h+Q|<1.2$ in the physical zone, the $\mathrm C$ branch of Eq.~\eqref{eq:pr-rotation} overlap the outgoing $\mathrm L$ leg. The paired sector is orthogonal to these modes. Variations of the sign and rotor terms act only on primed fields and annihilate the incoming $\mathrm L$ leg.

The commutator of the hopping and receiver bilinears reduces to the commutator of their one-particle matrices. The surviving product therefore uses the full intermediate propagator without an occupation projector. The receiver contributes the relative plane-wave phase at $n/2$. With the color and spin normalization of Eq.~\eqref{eq:pw-v} the response is
\begin{equation}
 \chi_n(T)=\frac{-i g_0\sqrt6}{n^{3/2}}\frac{\rho^*}{|\rho|}
 \sum_{Q_x}e^{i(Q_x-k_x)n/2}\!
 \int_0^T\!dt\,e^{i\varepsilon(|p|)T+i\varepsilon(|h|)t}
 \delta A_Q(t)\,u_+^\dagger e^{-iH_f(T-t)}J_o^D u_- .
 \label{eq:pw-front}
\end{equation}
For an eigenvalue $E$ of $H_f$ and either frequency $\alpha=\pm\omega_Q-\varepsilon(|h|)$, the time integral of $e^{-iE(T-t)-i\alpha t}$ is $T e^{-i(E+\alpha)T/2}\operatorname{sinc}[(E-\alpha)T/2]$. Keep both signs of $E$.

For the continuum waveform $\chi_\infty$ use $L$ in place of $n$ in lengths and Fourier normalizations, the Weyl Hamiltonian $-\boldsymbol\sigma\cdot k'$, current $-\boldsymbol\sigma\cdot\epsilon_o$ and frequency $\omega_Q=|Q|$. Sum axial harmonics through $|j|=8192$. With $c(z)=\tfrac34\operatorname{sinc}(3\pi z/4)$ and $m'=j-1$ take $f_{Q_x}\propto 2c(m')+c(m'+4/3)+c(m'-4/3)$. Convolve $\omega_Q f_{Q_x}$ with the slab indicator coefficients $c(j)$ to restrict $w$. Halving the cutoff changes the first arrival by less than $4\times10^{-9}$ in relative root mean square.

Figure~\ref{fig:arrival} compares the waveforms at fixed $L$. Sample at intervals of $0.04$ in units of $L/32$, using lattice time $T=n\tau/32$ at plotted time $\tau$. The first-arrival peak of $|\chi|$ occurs at $19.28$ for $n=32$ and $18.92$ in the continuum. Both peaks are about $6.68\times10^{-4}$. Over $[12,24]$ the relative error $\|\chi_n-\chi_\infty\|_2/\|\chi_\infty\|_2$ of the complex waveform, without time or phase adjustment, is $3.1\%$ at $n=32$. The nearest excited plane is five sites from the receiver. Up to half that light travel time the sampled response stays below $0.019\%$ of peak.

The frequency range matters. Keep only terms with both $\omega_Q\le0.54$ and $|E|+E_{\rm spec}\le0.54$, where $E_{\rm spec}$ is the energy of the spectator antiparticle at $q$ for $E>0$ and of the particle at $p$ for $E<0$. At $n=32$ this changes the first arrival by $10\%$ relative to the full lattice waveform.

At fixed $L$ the first-arrival error falls to $0.80\%$ for $n=64$ and $0.22\%$ for $n=128$. Over $[56,72]$, which includes the conversion delay, the errors are $19\%$ and $5.2\%$ for $n=32$ and 64, respectively, using $|j|\le4096$ for the continuum. Thus dispersion matters on later crossings even when the plane-wave contrast is well resolved. This propagation test concerns the specified source and receiver at finite resolution.
\begin{figure}[ht]
\centering
\includegraphics[width=6.76in]{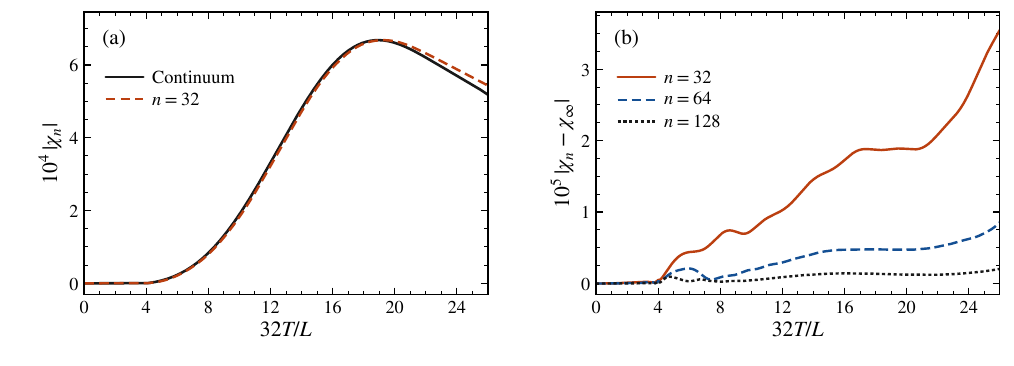}
\caption{First arrival at $x=L/2$ after a phase change in the slab $|x|<3L/8$ at fixed $L$. The uniform gauge modes are fixed and no energy filter is applied. (a) Magnitude of the retarded plane density response. (b) Absolute error in the complex waveform. Time is in units of $L/32$.}
\label{fig:arrival}
\end{figure}

\subsection{Energy of the interacting vacuum}\label{sec:prwave-vacuum}

We return to the static-charge probe of Sec.~\ref{sec:prwave-current}. Magnetic fluctuations distort the smeared fermion packet, while the electric field differentiates its transporters. We work with Eq.~\eqref{eq:pr-H} at $g_0=.01$, $a=1$ and volume $V=32^3$. Write $E_0$ for the vacuum energy and $t,m$ for the mean electric and magnetic energies per site.

Localizing the links near a flat connection lowers the magnetic energy and raises the electric energy. The fermion sea can offset part of either cost. We first put an upper limit on the total energy with a physical trial state. We then estimate how far the sea energy can fall at given electric and magnetic fluctuations. The trial state need not resemble the true vacuum. We use only its energy. The comparison resolves a small difference of extensive energies and relies on numerical Fourier sums and optimization. For the current test the useful numerical estimates are $m<37.31$ and $t+m<59.20$ per site. The first limits the mean plaquette fluctuation that distorts the source. The second limits the electric response of its transporters.

\lead{A physical trial state}
For an upper estimate of $E_0$ we localize links near the identity and correlate parallel links to reduce the plaquette energy. We choose a filled sea at the center of this distribution and restore Gauss's law by gauge averaging. We must pay both for localizing the links and for the imperfect alignment of the sea with the fluctuating fields.

Within each generation choose a periodic array of nearly parallel orientations of the pairing field. The small differences between them will let us construct a local color frame for imposing Gauss's law. At a node $4l+2\mathbf e_A$ of generation $A$ put $(\alpha,\beta,\zeta)=((-1)^{l_1},(-1)^{l_2},(-1)^{l_3})$ and take as nominal orientation
\[
 X_A^0=\tfrac{\sqrt{15}}4\mathbf e_A+
 \frac{iZ\mathbf e_A+\zeta(1+i\alpha)(\mathbf e_4+\epsilon_A\beta\mathbf e_5)}{4\sqrt7},
 \qquad
 Z=\begin{pmatrix}\alpha&\beta&\alpha\beta\\\beta&\alpha\beta&\alpha\\
 \alpha\beta&\alpha&\beta\end{pmatrix},\qquad
 \epsilon=(-1,-1,1).
\]
On the right the basis vectors are in color space, with $Z$ acting on the first three components. The eight nominal corners of each cube form a regular simplex in the real inner product, so their interpolation is nonsingular. At identity links use the sea of Sec.~\ref{sec:practical-flat} with one change. For charged $\mathrm L'$ at $1.2<|q|<4$ occupy the negative spinor of $b_{\rm L}$ in Eq.~\eqref{eq:pr-raw}. The Nambu occupation projector $P$ satisfies $1-2P=\operatorname{sgn}\mathcal A_0$ on the support of $G_0$, subscript zero denoting nominal fields. The trace $-\operatorname{Tr}[(1-2P)h]/4$ gives $-258.62503$ and $-562.53347$ per site from the two terms in Eq.~\eqref{eq:pr-h}. Keep this fermion vector fixed while spreading the links and rotors.

Use Gaussian Lie coordinates of width $\sigma=.0049$ per generator. Independently for each color and axis, correlate parallel links by a translation invariant matrix $C$. Impose reflection and transverse interchange symmetry, rotating the prescription between axes. Set the correlation of distinct links to zero for transverse separations $(0,0),(4,0),(4,4)$ and their images. Thus the distinct links on an ordered hop or in any one interpolation tree are independent. Map each link radially by matching cumulative probabilities to a Gaussian multiplied in density by a squared cutoff, one through radius $.042$ and decreasing linearly in amplitude to zero at $.046$. Exponentiate. Rotate each $X^0$ independently by this marginal with Lie vector divided by $\sqrt2$.

Write $K=C^{-1}$, $(D_sc)_{xy}=c_x-c_y$, $F=(D_s^* K D_s)^+D_s^*K$ with pseudoinverse. Starting at $C=I$, minimize the longitudinally relaxed harmonic energy with a penalty on Fourier eigenvalues $\widehat C_z$ of the $z$ links,
\[
 \frac{g_0^2}{8\sigma^2 V}\operatorname{Tr} K(1-D_s F)
 +\frac{144\sigma^2}{g_0^2}(1-\rho)
 +5000\left\langle{\rm dist}\big(.2401\,\widehat C_z,[.115,.70]\big)^2\right\rangle_k ,
\]
where $\rho$ is the nearest transverse correlation, the trace includes color and the average uses the periodic grid.

For a numerical prescription use $c_i=.2401\,\widehat C_i$ for links parallel to axis $i$ and $a_i=2-2\cos k_i$. Obtain $c_x,c_y$ by cyclic permutation of $c_z$. The objective above times $V$ is the sum over $k$ of
\[
 3\left[\sum_i\frac1{c_i}-
 \frac{\sum_i a_i/c_i^2}{\sum_i a_i/c_i}\right]
 +36(a_x+a_y)c_z+5000\,{\rm dist}(c_z,[.115,.70])^2 ,
\]
omitting the quotient at zero momentum. Start with $c_z=.2401$ on the full $32^3$ grid. Before each evaluation, at fixed $k_z$ project $c_z$ onto the constraints
\[
 \big\langle (1,u+v,2uv)c_z\big\rangle_{k_x,k_y}=(.2401,0,0),
 \qquad u=\cos(4k_x),\quad v=\cos(4k_y).
\]
The three functions are orthonormal in this average. Starting from a constant array preserves reflection and transverse interchange symmetries in exact arithmetic. Project the gradient of the sum onto the corresponding homogeneous constraints. Use limited-memory BFGS (SciPy L-BFGS-B, ten correction pairs, relative function tolerance $10^{-11}$ and gradient tolerance $10^{-14}$) and reject nonpositive spectra. Symmetrize the inverse transform of $c_z/.2401$ over reflections and transverse interchange, then round each correlation to the nearest $10^{-7}$. We obtain $\rho=.1813009$, spectrum in $[.467,2.921]$ and $V^{-1}\operatorname{Tr} K(1-D_s F)\simeq55.9627503$. The last digits can vary. Only the following checks on the rounded covariance enter the estimate.

\lead{Restoring Gauss's law}
To retain the filled sea, gauge average its rank-one Fock projector times the raw density in Haar and sphere measure. The resulting $M(U,X)$ transforms by conjugation. Use the columns of $\sqrt M\,\mathcal R(B)$ as a trial ensemble, with $\mathcal R$ the Fock action of site frames $B_x$ transforming by left multiplication. Each column satisfies Gauss's law. Their squared norms sum to one and invariant energies diagonal in $U,X$ have their raw averages.

At each root $4l$ transport the four orientations back along the two-step arms $+x,+y,+z,-z$, form the $5\times4$ matrix with these unit columns, take its isometric polar factor and complete to unit determinant. Right multiply by the inverse nominal frame. At each site take the polar factor $W$ of the mean of transported root frames. Use $B_x=W\exp[-\operatorname{tr}\log(W_*^\dagger W)/5]$ with principal logarithm and $W_*$ a single such frame transported at most seven steps.

To spread the electric cost, average over 8192 equally weighted shortest paths to roots, allowing repeats. Omit all arms and search within 15 steps per coordinate of the site through length 32. Number the paths by $j=1,\ldots,8192$. For each successive path minimize the sum of $1+2n_e$ on its edges plus $9(1+2n_r)+.00012j\,d_r^2$ at root $r$, with previous usage counts $n$ and distance $d_r$. Keep the first tie in breadth-first order $x,y,z,-x,-y,-z$. Averaging over the 64 starting sites modulo four, the sums of squared usage fractions are bounded by $.264932$ for edges and $.003671$ for roots. The maximum length is 31 and the rms at each site is below 19.

Measure angles by the operator norm of the principal log. Each link costs at most $d=.046\sqrt{2/5}$. Combining the two $z$ columns by sum and difference gives nominal singular value floors $(s_i)=(\sqrt2\,s,s,s,1/\sqrt{14})$, $s=\sqrt{15}/4$. The four columns change by Frobenius norm $e\le(4+\sqrt2)d$. Along the straight interpolation at fraction $t$ the polar differential into angular norm costs at most $(\sum_i(s_i-te)^{-2})^{1/2}$ including the determinant phase. Integration bounds the root angle by $-(\sum_i s_4^2/s_i^2)^{1/2}\log(1-e/s_4)<.972$. Thus the rms angle $\theta$ after transport at each site is below $.972+19d<1.53$ throughout the support. By convexity in squared angle the Hermitian part of the mean is at least $\cos\theta\,I$. The spectra of $W$ and $W_*$ both lie in the open right half-plane.

\lead{Electric cost of the trial}
The gauge average lets us remove much of a link variation by rotating its endpoints and nearby sites. For a unit left variation in raw coordinates change the gauge integration variable infinitesimally by $c=(1-.2P_X)F$ applied to that variation. Here $P_X$ acts at each node by projection onto the nine rotations moving $X^0$, vanishing elsewhere. The divergence of this change vanishes since the sitewise color blocks are symmetric and the structure constants antisymmetric. For frame variation $b=-i(\partial B)B^\dagger$ the squared derivative costs at most the mean of
\[
 \tfrac14|\partial\log p|^2+2\,{\rm Var}\,Q(c-b/2)+\langle Q(b)^2\rangle ,
\]
with $p$ the density after the change of integration variable and $Q$ the Hermitian site charge. Indeed the Hermitian part after removing the frame is a derivative of $\sqrt M$ with half the frame commutator subtracted. Lieb concavity gives joint convexity of $\|\sqrt A-\sqrt B\|_F^2=\operatorname{Tr}(A+B-2\sqrt A\sqrt B)$. Thus we can bound the squared norm before gauge averaging, giving the first two terms. The anticommutator gives the last.

Sum with factor $g_0^2/(2V)$. Writing $c$ for the full map, the Gaussian contribution is $g_0^2/(8\sigma^2)$ times
$\operatorname{Tr}(1-D_sc)^*K(1-D_sc)/V\le55.96276+.2^2(27/64)h\,s_*$,
where $h=(FF^*)_{xx}<.26591$ per color. The extra term follows by orthogonality at $F$ and the node support of $P_X$. Bound $D_s^*KD_s$ on the even sublattice by $s_*=7.602$, maximizing the mean of its symbol over eight aliases.

To estimate the accuracy of the Gaussian approximation we keep the radial cutoff and the Haar measure. Write $z,y$ for the Gaussian and radially transformed vectors in units of $\sigma$, and $w(y)$ for the cutoff amplitude. The joint density relative to Haar is proportional to
\[
 \exp[-z^T(K-I)z/2]\prod_{\ell}\frac{e^{-|y_\ell|^2/2}w(y_\ell)^2}{J_{\exp}(\sigma y_\ell)} ,
\]
where $\ell$ labels links and $J_{\exp}$ is the Jacobian of the exponential map. One-link radial integration gives
$24-\mathbb E|y|^2<1.107\,10^{-5}$,
$\mathbb E|2\nabla\log w|^2<3.85\,10^{-6}$,
$\mathbb E|y-z|^2<1.03\,10^{-8}$ and
$\mathbb E\|\partial z/\partial y-I\|_F^2<3.85\,10^{-6}$.
For a Lie vector $v$ use $|\nabla\log J_{\exp}(v)|\le.42|v|$ on the support from the product of squared sinc functions over positive roots.

We will use the fact that the radial map contracts distances. Write $|y|=s_{\rm c}(|z|)$ on one link and put $\phi(r)=r^2/2-23\log r$, $\psi(r)=\phi(r)-2\log w(r)$. Since $w$ is nonincreasing, $s_{\rm c}(r)\le r$. At a smooth interior maximum of $s_{\rm c}'$ the change of radial measure
$\log s_{\rm c}'=\psi(s_{\rm c})-\phi(r)+\mathrm{const.}$ gives
$\psi''(s_{\rm c})(s_{\rm c}')^2\le\phi''(r)\le\psi''(s_{\rm c})$.
The corner of the cutoff gives an upward jump of $s_{\rm c}''$ and hence no maximum of $s_{\rm c}'$. Since $s_{\rm c}'(0)\le1$ and $s_{\rm c}'(\infty)=0$, both eigenvalues $s_{\rm c}'$ and $s_{\rm c}/r$ of the differential lie in $[0,1]$.

For each link take the negative logarithmic derivatives of the density under left and right rotations and multiply by $\sigma$. Split them into their half-sum and half-difference. By integration by parts the projection of the half-sum onto linear Gaussian functions is $\lambda Kz$, $0\le\lambda\le1.000000311$. Subtracting $Kz$ and using independence of $[(K-I)z]_\ell$ and $z_\ell$ bounds the residual mean square per link by $5.64\,10^{-6}$. Here $K_{\ell\ell}<1.1452$ and the symmetric inverse exponential differential differs from identity by at most $.00018$. The half-difference is, up to sign, $\sigma[z_\ell,(Kz)_\ell]/2$, with covariance per color $5\sigma^2(C\circ K-I)/4$ by Wick contraction. For entrywise product $\circ$ the absolute row sum of $C\circ K-I$ is below $.309$. Apply $I-c^*D_s^*$ and $I-c^*D_+^*$ respectively, with $D_+$ taking endpoint sums. Use squared operator norm $<15.28$ for the first map and squared Frobenius norm per site $<297.1$ for the second. Parity eliminates their cross term. The link cost rises from about $29.1529$ to less than $29.1545$, rounded up to $29.155$. For rotors use the single-rotation Fisher information at width $\sigma/\sqrt2$ times $.8^2(27/64)h$ per site, since the nominal stabilizer costs zero. Including the factor $g_0^2/8$ gives less than $.075$.

The remaining charge terms depend on how rapidly the local color frames turn. To estimate this cost differentiate the polar factors in singular coordinates. With $x_i=s_i-e$, the sum of squared Frobenius derivatives of a root frame over arm generators is bounded by
$\tfrac45(\sum_i6/x_i^2+\sum_{i<j}8/(x_i+x_j)^2)$,
allowing two links per column. The rms of this bound is below $114.91717$ and that of $\sec^2\theta$ for the second polar projection below $1.057205$. The Gaussian logarithmic Sobolev inequality gives $\|f\|_p^2\le\|f\|_2^2+(p-2){\rm Lip}(f)^2$ for standard normal inputs and $p\ge2$. With contractivity of the radial map this yields $\|e\|_p^2\le2.5\sigma^2[9.6+.4(p-2)]$. For a path of length $l$ the angle $\theta_l$ of its transport satisfies
\[
 \|\theta_l\|_p^2\le l\|C\|\sigma^2
 \left[\frac{19.2}{(1+\nu)\operatorname{sinc}^2(31d/2)}+.4(p-2)\right],\qquad
 \nu=\sqrt{1-2.4\cdot31\|C\|\sigma^2}.
\]
Indeed Poincar\'e bounds the Frobenius variance by $12l\|C\|\sigma^2$, hence the scalar mean transport by $\nu I$ from below. Use tracelessness of the log to convert chord to angle. Add root and path bounds in norm. In the positive Taylor series for the root angle and arm cost combine powers from degree two on into a quadratic matching their sum at maximum $e$. Do likewise from degree ten in $\sec^2\theta$.

For derivatives $B_U,B_X$ with respect to link and rotor rotations in generator coordinates, Cauchy--Schwarz gives the spatial and ensemble average
\[
 \mathbb E\|B_U\|_F^2/V\le2(1.057205)[12(.264932)+.003671(114.91717)]<7.615 .
\]
Dropping the route term gives $\mathbb E\|B_X\|_F^2/V<.893$ since a rotor has one variation per arm and can enter two roots. Equivariance gives $B_U D_U+B_X\Pi_X=I$ for the actual link and rotor gauge variations. In contracting $B_U$ with $F_0=(D_s^*D_s)^+D_s^*$, replacing $D_U$ by $D_s$ and dropping the rotor term costs per site at most
$\sqrt{15\sigma^2\cdot7.615h_2}+\sqrt{.893(27/64)h_2/24}<.516$,
where $h_2=V^{-1}\operatorname{Tr}\{[(D_s^*D_s)^+]^2\}\simeq8.4269$ includes color. The first term uses the adjoint Casimir on three incoming links.

For site rotations with unit sum of squared coefficients over sites and generators, the trial sea has $\operatorname{Var}Q\le27.32$ and $\langle Q\rangle^2\le.0001$, as we show below.
At $c=F_0$, $\|F_0\|_F^2$ cancels the leading frame contraction. The cost is below $g_0^2[27.32(1.5\cdot7.615+2\cdot.516)+.0001\cdot7.615]/2<.01702$. Since $\|c-F_0\|_F^2/V<.488$, the frame costs about $.02786$, bounded by $(\sqrt{.01702}+g_0\sqrt{27.32\cdot.488})^2<.028$.

For opposite links $U,U'$ write $\alpha,\beta$ for the eigenvalues of $A\mapsto\mathbb E U A U'^\dagger$ on the identity and traceless parts. Contractivity gives $1-\alpha\le2.4\sigma^2(1-\rho)$ and positive correlation gives $24\beta+\alpha\ge|\mathbb E\operatorname{tr}U|^2\ge25(1-1.2\sigma^2)^2$. Thus the mean normalized plaquette trace $\alpha^2-24(\alpha-\beta)^2/25$ bounds the magnetic cost by $30[4.8\sigma^2(1-\rho)+6\sigma^4]/g_0^2\simeq28.3071<28.308$.
Each orientation lies within angle $(8+\sqrt2)d$ of the orientation two coarse steps away transported back. The nominal orientations there coincide. With all other variables fixed the support of the trial in the reset variable therefore lies in a cap of measure below $1.2\times10^{-6}$, costing in total less than $.094$ per site including the identity term.

\lead{Color charge of the trial sea}
To bound the two charge terms in the electric energy we compare the nominal sea with one having a uniform pairing field in each generation. Let $T$ be the Nambu generator of a site rotation normalized as above, with $\|T\|_F^2=240$. Wick contraction in the fixed trial sea gives
\[
 \operatorname{Var}Q=\tfrac12\operatorname{Tr}PT(1-P)T,\qquad
 \langle Q\rangle^2=\left(\tfrac14\operatorname{Tr}[(1-2P)T]\right)^2.
\]

First set $Y_*=\mathbf e_A$ throughout generation $A$, keeping the negative spinor of $b_{\rm L}$ on charged $\mathrm L'$ for $1.2<|q|<4$. Fold the four primed momentum images of the resulting projector $P_*$ onto the four attachments of each integer site and Fourier transform on the antiperiodic grid. In the charged rows the normal and anomalous densities factor into orbital matrices times $I$ and $\mathcal N(Y_*)$, respectively. Indeed a unitary change of hole basis removes the constant pairing matrix from the paired block. Write $c_d,f_d$ for the squared Frobenius norms of these $20\times20$ orbital matrices at displacement $d$. Their sums over $d$ are about $9.258846$ and $.741154$, respectively.

For a fundamental generator $x$ with $\operatorname{tr}x^2=1/2$, its action $x_{16}$ on the sixteen flavors has $\operatorname{tr}x_{16}^2=2$. Differentiating the congruence law of $\mathcal N=\mathcal N(Y_*)$ gives
$\operatorname{tr}(x_{16}\mathcal N x_{16}^t\mathcal N^\dagger)=8|xY_*|^2-2$.
Thus the three-generation charge covariance in direction $x$ at transfer momentum $k$ is
\[
 60-6\widehat c(k)+\left(8\sum_{A=1}^3|x\mathbf e_A|^2-6\right)\widehat f(k),
\]
with unnormalized Fourier sums. The three directions are orthonormal, so the sum of squared lengths is at most $\operatorname{tr}x^2$. Testing both endpoints $-6,-2$ of the coefficient interval on the periodic grid gives a maximum below $19.257$, at $(\pi,\pi,\pi)$. This bounds the variance for an arbitrary unit site rotation in the uniform sea.

We now restore the nominal orientations. At a primed site $y$ of generation $A$ put $\delta_y=|Y(y)-\mathbf e_A|$. The 64 triples of distances to the nearest cube faces, each distance $1,3,5,7$ in quarter steps, give $\delta_{\max}<.220865$ and $\overline{\delta^{14}}<1.502\times10^{-11}$, where the bar denotes a spatial mean. Indeed the centroid of a face with $k$ corners has length $L_k=\sqrt{1-(1-1/k)/14}$. Its pole has real component $\sqrt{15}/(4L_k)$ along $\mathbf e_A$, and the inner product of two nested poles is the smaller centroid length divided by the larger. These scalar products suffice to normalize the eight-bin average of Sec.~\ref{sec:practical-pairing}.

Only the block containing all $\mathrm R'$ and the $\mathrm L'$ modes with $|q|\ge4$ changes. Let $\Pi_R$ restrict this block to $\mathrm R'$. Denote its nominal and uniform resolvents by $R(\omega)=(\mathcal A_0-i\omega)^{-1}$ and $R_*(\omega)=(\mathcal A_*-i\omega)^{-1}$, extended by zero on the other modes. To bound $R(0)\Pi_R^\dagger$, set $a_{\rm L}=0$ in the rotated equations of Sec.~\ref{sec:practical-flat}. Write $T_Y$ for the skew pairing there and use $s,p,z$ of Eqs.~\eqref{eq:pr-wilson} and~\eqref{eq:pr-raw}. On the antiperiodic grid $p<1$, so with $K_{\rm R}=s/(1-p^2)$ we have $u=zK_{\rm R}v$ and $a_{\rm R}=K_{\rm R}v+T_Yv$. The uniform skew pairing $T_*$ commutes with $K_{\rm R}$. Since $Y\cdot\mathbf e_A\ge\sqrt{15}/4$ in the real metric, $\|T_Y-\sqrt{15}T_*/4\|\le1/4$. Thus the cross term in $\|a_{\rm R}\|^2$ has magnitude at most $\|K_{\rm R}v\|\|v\|/2$ and
\[
 \|a_{\rm R}\|^2\ge\tfrac34(\|K_{\rm R}v\|^2+\|v\|^2)
 \ge\tfrac34(\|u\|^2+\|v\|^2),
 \qquad \|R(0)\Pi_R^\dagger\|^2\le4/3 .
\]
For the uniform field the cross term vanishes. The $\mathrm R'$ block of $\mathcal A_*^{-2}$ is $(1+z^2K_{\rm R}^2)/(1+K_{\rm R}^2)=1-(1-z^2)p^2$, with mean $M<.720191$ over the antiperiodic grid using the shortest representative of each of the four primed images.

Applying Jensen's inequality to $\lambda/(1+\omega^2\lambda)$ in the spectral measure of the inverse square gives
\[
 \|R(\omega)\Pi_R^\dagger\|^2\le\frac1{3/4+\omega^2},\qquad
 \frac{\|\Pi_R R_*(\omega)T\|_F^2}{\|T\|_F^2}
 \le\frac25\frac{M}{1+\omega^2 M}.
\]
The second bound uses translation invariance and the flavor independence of the uniform kernel after rotating holes. This lets us sum the squared generator coefficients on its input columns and take the spectral average on its $\mathrm R'$ rows. These account for eight of the twenty orbitals, giving the fraction $2/5$. The pairing change has norm at most $\delta_{\max}$ and acts only on $\mathrm R'$. For $\mathcal C=1-2P$, $\mathcal C_*=1-2P_*$ the resolvent identity for the sign and Cauchy--Schwarz in $d\omega/\pi$ therefore give
\[
 \frac{\|(\mathcal C-\mathcal C_*)T\|_F}{\|T\|_F}
 \le D=\sqrt{2/5}\,\delta_{\max}(4M/3)^{1/4}.
\]
By Wick's formula the angle between $T$ and $\mathcal C T\mathcal C$ in the Frobenius metric is $2\arcsin\sqrt{\operatorname{Var}Q/60}$. Changing either factor $\mathcal C$ costs a relative chord at most $D$. Thus
\[
 \operatorname{Var}Q\le60\sin^2\big(\arcsin\sqrt{19.257/60}+2\arcsin(D/2)\big)<27.32.
\]

To estimate the mean charge we use a further symmetry of the changing block. All terms in this block except the Clifford pairing are flavor independent. Its local $\mathrm{Spin}(10)$ charge transforms as a bivector under proper rotations. Complex conjugation of $Y$ reflects five axes and is implemented by spin time reversal, whose antiunitarity gives an extra minus sign on the reflected Hermitian generators. If the field spans at most seven real directions, rotations of its orthogonal complement eliminate all components involving that complement. A reflection there eliminates the rest. Polarize the Taylor coefficients about $\mathbf e_A$, taking each variation along one fixed vector with arbitrary spatial profile. Through degree six this uses at most six directions besides $\mathbf e_A$, so all these coefficients vanish.

For the nominal field the only allowed plane of rotation is spanned by the two real axes among $\mathbf e_1,\mathbf e_2,\mathbf e_3$ other than $\mathbf e_A$. These planes give orthogonal color generators between generations. In the corresponding normalized $\mathrm{SU}(5)$ generator the real-plane part acts with eigenvalues $\pm1/4$ on the spinor, giving squared Nambu norm $32$ on the primed fields at one site. The trace factor $1/4$ and orthogonality between sites thus give a factor $32/16=2$ per generation in the squared mean.

In the exact resolvent remainder after degree six use Schatten index 14 on each of seven pairing changes and operator norms on the eight resolvents to bound the Frobenius norm. The seven uniform resolvents touching $\mathrm R'$ cost at most $(1+\omega^2)^{-1/2}$ each. The nominal one costs at most $\sqrt{4/3}$ times this. Since $\int_{\mathbb R}(1+\omega^2)^{-4}d\omega/\pi=5/16$, we obtain
\[
 \langle Q\rangle^2\le
 3\cdot2\cdot\frac43(5/16)^2\,256V\,\overline{\delta^{14}}<.0001 .
\]
Here $256$ counts the $\mathrm R'$ Nambu indices per site and generation.

\lead{Cost of changing the sea}
We estimate the misalignment of the nominal occupied states without assuming a spectral gap on fluctuating links. Write $\|B\|_p^p=\mathbb E\operatorname{Tr}|B|^p/V$ including Nambu doubling and all generations. For changes of the $\mathrm L'\mathrm L',\mathrm L'\mathrm R',\mathrm R'\mathrm R'$ hopping blocks and of $\mathcal W_U[G]$ we use the following upper estimates,
\[
\begin{array}{c|cccc}
 &\mathrm L'\mathrm L'&\mathrm L'\mathrm R'&\mathrm R'\mathrm R'&G\\ \hline
 \|\delta B\|_2&.0931&.1329&.3823&.060\\
 \|\delta B\|_4^2&.00147&.00249&.02438&\text{--}\\
\end{array}
\]
For an ordered path let $d_{\rm hop}^2$ sum squared traversal counts on distinct links. An axial distance $32w+t$, $0\le t<32$, contributes $32w^2+(2w+1)t$. In representation $r$ use $\sqrt v$ for the rms transport change in normalized color trace and $v/2$ for the mean change, $v=C_2(r)\sigma^2d_{\rm hop}^2$, by Taylor expansion in each independent link. Sum absolute contributions within winding classes before adding their squares. This gives $\|\mathbb E\delta G\|_2<.000375$ and a cost below $.022$ for $D$ using the Frobenius norm times square root of rank per output block. For primed hops on a $128^3$ Fourier grid count an omitted coefficient and its inner alias in the same residue modulo 32. Bound tails by Cauchy--Schwarz with weights $\sum_i(d_i/64)^{12}$ at displacement $d$ and Parseval on sixth derivatives. For $D$ use weights $\sum_i(d_i^2+d_i^8/11^6)$ on the full sum.

For the fourth moments of each hopping block, differentiate the ordered link products of Sec.~\ref{sec:practical-assembly} at the identity. This gives the divided differences of Eq.~\eqref{eq:pw-current} with the corresponding folded hopping symbol in place of $H_{\mathrm L}$ and general incoming and transfer momenta. Average the six responses and contract four copies by Wick's rule with the covariance of the original Gaussian links, before applying the radial map. For an insertion on axis $i$, the two other axes can each carry the incoming or outgoing momentum. The weights are $1/3$ each for both incoming or both outgoing and $1/6$ for each mixed assignment.

For the nonlinear terms weight absolute hopping coefficients by the fourth norms of $\cosh Z-1$ and $\sinh Z-Z$ for a scalar normal $Z$ of variance $v$. This bounds even and odd remainders by absolute Wick contraction, charging a Casimir per pair. For $v>.8$ use unitarity to replace the weights by $2,1+3^{1/4}\sqrt v$.

Include the change of the linear term under the radial map in the odd remainder. Write $w_2=\mathbb E|y-z|^2$ on one link in the Gaussian coordinates above. Since the differential of $z\mapsto y$ lies between zero and identity, Gaussian Poincar\'e applied to $|y-z|^2$ gives $\mathbb E|y-z|^4\le4w_2+w_2^2$. With traversal counts $n_e$, isotropy in 24 dimensions and independence of distinct links on the path bound the additional fourth power in normalized color trace by
\[
 3\sigma^4 C_2(r)^2\left[
 \frac{4w_2+w_2^2}{24\cdot26}\sum_e n_e^4+
 \left(\frac{w_2}{24}\right)^2\left(\sum_e n_e^2\right)^2\right].
\]
Add its fourth root to the odd weight for that path.

Fold absolute remainder kernels over windings separately for each attachment. For each kernel $K$ evaluate $\operatorname{Tr}[(K^\dagger K)^2]/V$ on the $32^3$ Fourier grid with multiplicity $12\dim r$. For linear, odd remainder and even remainder fourth norms $L,O,E$ use $(L+O)^4+6(L+O)^2 E^2+E^4$ by Gaussian parity.

\lead{Variation of the pairing field}
Normalizing a nearly singular list can amplify a small rotation. Group the FCC positions by the three distances to the nearest faces, each taking values $1,3,5,7$ in quarter steps, in the order of axes used for that generation. We bound the moments uniformly over orientations in each of the 64 equally frequent classes, then average these bounds. Actual fluctuations can differ under reflections since the real simplex Gram matrix need not fix complex scalar products.

For a face of $k$ corners let $N$ contain the transported orientations as real columns, with nominal $N_0^TN_0=(1-a)\mathbf1\mathbf1^T+aI$, $a=1/14$. Let $T_{ij}$ count shared links on the routes to the output, adding $1/2$ to the diagonal for the independent rotors. Write $\ell_i=T_{ii}$, $\bar\ell$ for their mean and $Lp_0$ for the nominal centroid with unit pole $p_0$, $L^2=1-a(1-1/k)$. For centroid change $\delta m$ put $E=(N-N_0)(I-\mathbf1\mathbf1^T/k)/\sqrt a$, $Z=\|E\|_F$, $f=|\delta m|/L$, $r=|E^Tp_0|$. With $q=1.2\sigma^2$, $v=.4\sigma^2$ and $A=\sum_{ij}T_{ij}(N_0^TN_0)_{ij}$ use
\[
\begin{aligned}
 L^2\mathbb E f^2&\le 2qA/k^2+q^2\bar\ell^2,\qquad
 a\mathbb E Z^2\le2q\big[\sum_i\ell_i-(1-q)^{\max(24,2\max_i\ell_i)}A/k\big]+q^2\sum_i\ell_i^2,\\
 a\mathbb E r^2&\le v\sum_i\ell_i u_i+L^2q^2\sum_i(\ell_i-\bar\ell)^2,\qquad
 u_i=1-L^2(1-q)^{2\ell_i}.
\end{aligned}
\]
Indeed a link attenuates the mean by at most $q$. In scalar products of columns the shared links cancel, giving the covariance terms in the first line. The last uses Poincar\'e along the pole direction, where a tangential variation costs the sine of the angle to $p_0$.

In standard normal coordinates the squared gradient bounds for $f,Z,r$ are $v\sum_{ij}T_{ij}/(kL)^2$, $v\|T\|/a$ and $v\|T\|W^2/a$, respectively, with $W=\max_i\sqrt{1-(N_i^Tp_0)^2}$ for columns $N_i$. Use $\mathbb E W^2\le\max u_i+2\sqrt{v\sum_i\ell_i u_i}$ by Poincar\'e on the individual squared sines, and squared gradient bound $v\max\ell_i$.
We need higher moments to allow for large rotations of an individual pole. For $g=f,W,r$ apply the Gaussian Poincar\'e inequality to $g^j$ and iterate through order sixteen,
\[
 \mathbb E g^{2j}\le(\mathbb E g^j)^2+j^2\mathbb E[g^{2j-2}|\nabla g|^2] .
\]
Interpolate odd moments by Cauchy--Schwarz. For $r$ apply H\"older with the moment of order $2j$ of $W$ and solve the resulting scalar inequality.

To control nearly singular lists, cut $Z,f$ at their rms bounds plus nine times their respective Lipschitz constants. Gaussian concentration bounds the exceptional probability by $2e^{-81/2}$. On this set use the maximum chord of two. Elsewhere projection of $p_0$ onto the centered columns has norm at most $\min(Z,r/(1-Z))$ by the nominal singular values. After normalization the squared face chord is at most $2[f^2+r^2/(1-Z)^2]/(1+\sqrt{1-Z^2-f^2})$. Use the cutoff for $f$ in the radical. Average increasing weights of $Z$ by upper steps every quarter Lipschitz unit above its rms bound. At $t$ such units above the bound multiply each increment by the smaller of the full moment and the rms of that power times $e^{-t^2/4}$. For a vertex use $f$ alone.

Combine the face chords in norms of orders two, four and eight by the triangle inequality with the weights of the eight bins of Sec.~\ref{sec:practical-pairing}. Divide by the nominal blend length to bound the relative blend error $x$. If the weights on distinct faces have Euclidean norm $w$, nesting gives actual length at least $w$. Writing $u$ for the ratio of actual to nominal length gives $x^2=(1-u)^2+u|\delta Y|^2$. Hence $|\delta Y|^2\le x^2+4x^4/(1+w)^4$. The resulting spatial and ensemble averages of the bounds on the second and fourth moments are $.00039205428$ and $8.075109\times10^{-7}$. We allow $.0003921$ and $8.08\times10^{-7}$.

\lead{Change of the occupied subspace}
We can now bound the sign term using only the nominal gap and moments of $B=\mathcal A-\mathcal A_0$. Here $\gamma=.04$ as in Sec.~\ref{sec:practical-assembly}. In a common eigenbasis of $\mathcal A_0,G_0$ write $a_j=|\lambda_j(\mathcal A_0)|$, $g_j=(G_0)_{jj}$. On $g_j\ne0$ we use bounds $13,1.08$ for $\mathcal A_0^{-2}$ and its $\mathrm R'$ compression, respectively. On the complement, entirely $\mathrm L'$, use 35. For a short check repeat the commutator estimate of Sec.~\ref{sec:practical-flat} using unit weights and actual nominal chords. The poles are normalized face centroids. Over 256 FCC sites modulo four the half-commutator bound is $.067198$, giving $\|\mathcal A_0(u,v)\|^2\ge.932802\|v\|^2$ on the pairing-dependent block. Reserve $\|v\|^2/13$ and use the rest, $d_0=.932802-1/13$, on $w$ in the estimate for $u$. The inverse coefficient there is below $11.760$ on the antiperiodic grid. For decoupled $\mathrm L'$ the inverse squares are below $7.088$ on multiplier support and $34.696$ off it.

On multiplier support the mismatch $[1-\operatorname{sgn}(\lambda_j)S_\gamma(x)]/2$ at eigenvalue $x$ is bounded by $(x-\lambda_j)^2/(|x|+a_j)^2$, including the smoothing region since $a_j\ge1/\sqrt{13}$ there. Thus before multiplying by $\Lambda/2$ its nominal-multiplier cost is at most $I=V^{-1}\mathbb E\sum_j g_j^2\langle j|B(|\mathcal A|+a_j)^{-2}B|j\rangle$. Replacing $\mathcal A$ by $\mathcal A_0$ gives $J\le.401$. Indeed $4(g_i^2+g_j^2)/(a_i+a_j)^2\le k_i+k_j$ with $k_i=a_i^{-2}$ on support and $7.1$ elsewhere, since $35(\sqrt[3]4-1)^3<7.1$. The blockwise triangle inequality with pairing and hopping added in quadrature gives
\[
 4J\le(\sqrt{13}\,.0931+\sqrt{1.08}\,.1329)^2+
 (\sqrt{13}\,.1329+\sqrt{1.08}\sqrt{.3823^2+768\cdot.0003921})^2 .
\]
There are $4\cdot16\cdot2\cdot2\cdot3=768$ pairing indices counting positions, flavors, spins, Nambu doubling and generations. Only 720 are charged.

We must still allow the denominators in $I$ to change. The identity $(|x|+a)^{-2}=(4/\pi)\int_0^\infty au^2\,du/[(a^2+u^2)^2(x^2+u^2)]$, the resolvent identity at $iu$ and Cauchy--Schwarz give $I-J\le\sqrt{IR}$. The second square $R$ integrates $\sum_j 4g_j^2 a_j\mathbb E\|B(\mathcal A_0-iu)^{-1}B|j\rangle\|^2/[\pi V(a_j^2+u^2)^2]$ over $u>0$. With $H=\mathcal A_0^{-2}$ and $\Pi$ projecting onto multiplier support, Schatten H\"older gives
\[
 R\le\frac4\pi\int_0^\infty\|B j(H)B\|_2\,\|B\Pi f(H)B\|_2\,du,\qquad
 j(x)=\frac{x}{1+u^2x},\qquad f(x)=\frac{x^{3/2}}{(1+u^2x)^2}.
\]
For either middle operator with norm and $\mathrm R'$ compression bounded by $l,r$, use $(\sqrt{.00396l}+\sqrt{.073r})^2$ from the fourth moments, by splitting the inputs of $B$ into $\mathrm L',\mathrm R'$. For the latter $.073$ covers $.00249+\sqrt{r_4^2+6r_4p_4+p_4^2}$ with $r_4=.02438$ and $p_4=\sqrt{768\cdot8.08\times10^{-7}}$. Odd powers of the pairing drop out of the trace. Use $j(35),j(1.08)$ and for $f$ its maximum on $[0,13]$ and its least nondecreasing concave majorant there at $1.08$ by scalar Jensen. Join the origin to $f$ at $\min(13,1/(3u^2))$, using the limit at $u=0$, follow $f$ to its maximum and continue horizontally. Left sums through eight at step $.001$ and the $u^{-5}$ tail give $R<.088$. The multiplier change $\delta G$ adds at most $\|\delta G\|_2$ to the square root of the mismatch since the scalar mismatch is at most one. For the change of $-\operatorname{Tr}G^2$ drop the negative square and use the mean change on the 720 charged indices. The cost is at most
$\Lambda[(\sqrt{J+R/4}+\sqrt R/2+.060)^2+\sqrt{720}\,.000375]/2<.574$.
The first three positive terms in the trial energy are the electric costs of the links, rotor rotations induced by the gauge average, and the color frame. Adding the magnetic, reset and two fermion costs gives the numerical estimate
\[
 \begin{aligned}
 E_0/V&\lesssim -258.62503-562.53347+29.155+.075+.028\\
      &\quad+28.308+.094+.022+.574=-762.90250 .
 \end{aligned}
\]
We use the more conservative $-762.8897$ below.

\lead{Electric and magnetic fluctuations}
Concentrating the links near a flat connection costs electric energy. For free fields the transverse oscillators contribute $24\sum_k|\widehat k|/V\simeq57.30$ per site to the vacuum energy. We can recover nearly this much directly on the compact group. The idea is to use plaquette fluctuations to put a lower bound on the electric energy, retaining the momentum dependence of the lattice curl.

For a normalized wave function $\psi$ write $\rho(U)=\|\psi(U)\|$, taking the norm over all matter variables. Of the electric energy $t$ per site, $t-u_e^2=g_0^2\|\nabla\rho\|_2^2/(2V)$ comes from the derivative of the norm. The remaining $u_e^2\ge0$ comes from derivatives orthogonal to the wave function in the real inner product. For any smooth real link vector field $Y$, Haar integration by parts gives
\[
 \frac{\langle\operatorname{div}Y\rangle}{2V}
 =-\frac1V\int dU\,\rho\,Y\cdot\nabla\rho
 \le 2\sqrt{(t-u_e^2)\frac{\langle |Y|^2\rangle}{2g_0^2V}} .
\]
For plaquette $r$ set $b_r=\|U_r-I\|_F$, the Frobenius norm, and $p_r=\Pi_g(U_r-I)$ with $(\Pi_g B)^\alpha=2\operatorname{Im}\operatorname{tr}(t^\alpha B)$. Then $|p_r|^2\le2b_r^2$ and $\sum_r\langle b_r^2\rangle=g_0^2Vm$. Thus for $Y=Jp$ with any contraction $J$ the right side is at most $2\sqrt{(t-u_e^2)m}$.

At identity links the divergence contains the trace of the lattice curl times $J$, maximized by the transpose of its polar factor. To extend this test let $D$ differentiate plaquettes with respect to links, using left multiplication for both tangent coordinates. For axes $i<j$ start at $x+\mathbf e_i$ relative to the lowest corner $x$, following $(j,-i,-j,i)$. Each incidence $D_{re}$ is adjoint transport along the prefix preceding link $e$. For a reversed traversal include the inverse link in the prefix and negate the transport. We have $\|D\|^2\le12$. Indeed, split each plaquette variation into differences of outgoing variations at the lowest corner and incoming variations at the highest, transported from the respective vertex frames. Bound the square by twice the sum of squares. At each vertex the three pairwise squared differences sum to at most three times the sum of the three squares, for each of the two lists.

Take $J$ to be the link-by-plaquette block of $j(\mathcal C_{\rm curl})$ with $\mathcal C_{\rm curl}=\left(\begin{smallmatrix}0&D\\D^T&0\end{smallmatrix}\right)$ and
\[
 j(s)=\sum_{h=1,3,\ldots,13}c_h P_h(s),\qquad
 P_0=1,\quad P_1=s,\quad P_2=s^2-4,\quad P_{h+1}=sP_h-3P_{h-1}\quad(h\ge2).
\]
Use the following coefficients in order, all divided by $1.000000186191$,
\[
 \begin{array}{rrrr}
 .423467557725268 & -.045068870355414 & .007053640156711 & -.001114663443212\\
 .000157286744898 & -.000017973601729 & .000001351238311 .
 \end{array}
\]
To verify contraction bisect $[0,1]$ until the Bernstein coefficients of $j(\sqrt{12x})^2$ on each interval are at most one. Both links and faces have degree four in the incidence graph. Thus $P_h(\mathcal C_{\rm curl})$ sums signed transports along paths of length $h$ without immediate reversals.

For the divergence, start each path at a link $e$ and end at a face $r$. Differentiate its contribution to $Y_e$ along $e$. The terminal term requires $e\in r$. Close the path by this incidence and extract its total sign $\sigma$, leaving an adjoint holonomy $O$. The term is $\sigma\operatorname{Tr}(O M_r)$ with $M_r$ the left derivative of $p_r$, or its transpose if the last prefix contains $e$. Indeed differentiating that prefix adds $\operatorname{ad}(p_r)=M_r^T-M_r$ in the basis $it^\alpha$. At each internal face only a traversal with $e$ in exactly one of its two prefixes contributes. Close the path up to this face with the incidence of $e$. The resulting trace pairs this holonomy with $\operatorname{ad}$ of the transported $p_r$, up to sign.

Fill each closed link word with $A$ plaquettes. Recursively cancel inverse steps separated only by steps on other axes, counting one plaquette per crossed step and minimizing the sum over cyclic choices. Lengths here permit no winding. The contraction $M_r$ has trace $24-2.4b_r^2$, and $24-\operatorname{Tr}(\operatorname{Ad}W)\le5\|I-W\|_F^2$ for fundamental holonomy $W$. The latter chord is at most the sum of the filling chords. Average the test over translations and cubic rotations so each squared chord costs $g_0^2m/3$. Expanding $O M_r$ about identity and using Frobenius Cauchy--Schwarz therefore costs at most $2.4+6.929A+5A^2$ in these units when $\sigma c_h>0$, and zero otherwise. An internal term costs $10A$ since $\operatorname{ad}(v)$ is traceless with Frobenius norm $\sqrt5\,|v|$.

Sum over the three starting links at one site, counting each internal contribution for every continuation of the path. In order of increasing $h$ the sums of internal areas are $(0,0,0,102,2646,36582,439752)$ and the flat half-divergences per unit coefficient are $(144,0,-576,0,1728,576,-2304)$. Weight the losses by $|c_h|/6$ for the half-divergence in units of $g_0^2m$. Their sum is below $8.023074$. Set $Z=57.174746$, $k=.0008023074$ and choose the variational coefficient $\lambda_{\rm curl}=.9994$. The excess $\mathcal E_{\rm exc}$ above the resulting uncertainty estimate is nonnegative by the arithmetic--geometric mean inequality,
\[
 2\sqrt{(t-u_e^2)m}\ge Z-km,\qquad
 \mathcal E_{\rm exc}=t-u_e^2+\lambda_{\rm curl}^2m-\lambda_{\rm curl}(Z-km)\ge0 .
\]

\lead{The energy of the filled sea}
The vacuum can pay for magnetic fluctuations by lowering the energy of the sea. To limit this effect, minimize over fermions at fixed links and pairing field in Eq.~\eqref{eq:pr-h}. We can drop the nonnegative rotor energy and bound each centered quadratic term below by minus a quarter of the trace norm of its particle--hole matrix.

The smoothed sign is a contraction, so its term costs at most $p(U)=\Lambda\|\mathcal W_U[G]\|_F^2/4$, summing over generations. Its infinite-volume value per site at identity links is $p_\infty=\Lambda(408+360\langle g^2\rangle)/2\simeq562.533476435$, with a primed zone average. On the torus we find $-.074902\le p(I)-Vp_\infty\le-.074862,\  p(U)-Vp_\infty\le .041514$. To check the second estimate, use convexity to treat each order of axes separately. For order $xyz$, displacements differing by $32w$, $w\ne0$, interfere with sign $(-1)^{\sum w_i}$. If $w_xw_z=0$, cyclicity of the spatial and color trace removes dependence on the first displacement. Sum the signed autocorrelation at $32w$ before taking absolute values. Otherwise put $\eta$ equal to the primed Fourier coefficients of $1-g$ and allow $2|\eta(32w)|+\sum_d|\eta(d)\eta(d+32w)|$. Radial sine integration through distance 192 gives a total absolute allowance $.087183$ in box energy, including the tail estimated by integrating by parts nine times ($|\eta(d)|\le3\times10^7/|d|^{10}$). The normalized real trace in $\mathbf{10}\oplus\overline{\mathbf5}$ lies between $-(1+16\cos^5(\pi/5))/15$ and one by the exterior-square character. For example $2\operatorname{Re}(1+\operatorname{tr}_{\mathbf{10}\oplus\overline{\mathbf5}} U)=\det(1+U)$. To locate the extrema, varying two eigenvalues at fixed product sweeps out a segment on which both real characters are affine. Maximizing the squared fundamental trace modulus among extrema thus forces all eigenvalues equal. For a sharper estimate multiply the signed identity result by the midpoint of this interval and the absolute allowance by its half-width, then add.

\lead{Estimating the hopping energy}
A bound using only the mean square hopping overestimates the energy gained by filling a dispersive band. To resolve the momentum dependence of the trace norm, split the normal matrix $\mathcal W_U[D]$ into output rows $\mathrm L,\mathrm R,\mathrm L'$ and apply the triangle inequality. Include all inputs in each row and all four attachments in the last. Use convexity again to fix order $xyz$, averaging the estimates over axis permutations and even sign flips. Write $H$ for one such row, with traces normalized per site, spin and color. For square filters $B,F$ on the output and $\tau>0$, its contribution per site is bounded by
\[
 \frac{45}{2}(\alpha/\tau+\tau\beta),\qquad
 \alpha=\|I-BF\|_F^2+\|F\|_F^2,\qquad
 \beta=\|H\|_F^2+\|BH\|_F^2 .
\]
Indeed the minimum of $\alpha$ over $F$ is $\operatorname{tr}(I+B^\dagger B)^{-1}$. Insert $(I+B^\dagger B)^{\pm1/2}$ in the trace norm and apply Cauchy--Schwarz. The factor 45 accounts for three generations, fifteen colors, two spins and the factor $1/2$ for normal hopping.

Use scalar filters with $B$ in order $yzx$ and $F$ in order $xyz$, so the two $x$ segments in each product merge. To reproduce the calculation, use displacements $(i,j,k)$ in half steps with even sum, extend by reflections and $j\leftrightarrow k$, and set omitted entries to zero. The following three lists give $B$ in lexicographic order. For $\mathrm L,\mathrm R$ use even coordinates $0\le i\le8$, $0\le k\le j\le4$ and divide by $10^7$. For $\mathrm L'$ take $0\le i\le10$, $0\le k\le j\le8$ and divide by $10^4$.

\begingroup\footnotesize\ttfamily\raggedright
\noindent\hangindent=2.5em\hangafter=1\makebox[2.5em][l]{L}\ignorespaces
6102750 1006738 127840 79830 66885 26737 1008646 128699 105993 67827 36385 26525 83950 73431
39684 29512 29375 16925 42196 26941 26967 19672 15549 10888 15071 14526 11603 8545 7808 4548\par
\noindent\hangindent=2.5em\hangafter=1\makebox[2.5em][l]{R}\ignorespaces
6886821 895746 114492 61878 30743 7430 896176 114702 55898 30863 12931 5136 62848 31849 13565
7887 5498 1975 12925 5976 4272 2552 1590 770 2098 1553 996 618 494 222\par
\noindent\hangindent=2.5em\hangafter=1\makebox[2.5em][l]{L'}\ignorespaces
192749 -12340 -1646 2231 85 1336 2858 -1146 -158 -522 48 90 -278 113 160 -268 167 -255 -348 292
58 -73 94 75 -78 -30442 616 3574 992 -572 -1096 -1425 102 32 520 424 252 -235 -255 -190 -83 -164
36 81 41 -23266 5410 4317 941 975 507 -1663 182 876 -296 -139 -79 979 318 2 -122 192 -17 -108 3
213 147 19 -43 -80 9498 756 775 -997 -797 -695 344 -70 -13 390 138 -30 -856 -510 -45 53 -187 -53
152 76 8421 -4892 -2886 -884 -1223 -43 -279 424 -3 -51 308 243 -146 -57 19 -125 -8 -73 -178 190
308 184 17 -45 -62 -3783 675 149 648 757 549 389 112 -53 417 -62 -110 -140 -53 -36 50 -26 106 16
-96 -3217 3419 1837 506 268 -371 115 -490 -392 -233 -179 -183 -372 -197 -36 65 -199 9 249 49 126
0 -19 39 75 1080 -1214 -337 -371 -419 -73 -262 -134 127 -208 -15 19 333 143 39 -84 -32 -25 -94
-58 1344 -1770 -818 261 295 323 122 536 207 447 104 64 231 319 52 31 196 26 -36 -31 -118 -39 4 38
32 228 816 203 -176 -110 -260 -214 -314 -63 -205 -74 -43 -216 -184 -99 -13 0 18 48 39 -1057 296
-89 -331 -274 230 97 107 -35 40 70 22 125 64 24 35 12 50 26 -12 65 41 -3 -8 -18\par
\endgroup

Minimize $\alpha$ at identity links by least squares with the coordinate radii of $F$ equal to 31 minus those of $B$, rounding to multiples of $2^{-26}$. Form $H$ on a $128^3$ Fourier grid, splitting Nyquist terms equally between lifts. For the error compare to $256^3$, summing absolute coefficient differences within each residue modulo 32 before squaring. For the remaining tail apply Cauchy--Schwarz in each residue with weights $\sum_i d_i^8$ on cell displacements $d$ outside the open cube of radius 128. The corresponding squared norms from axial fourth derivatives are bounded numerically by $178838,702424,567953$. Including both the missing and aliased copies and using the row rank gives allowances $.004354,.009200,.016638$ per site.

\lead{Interference between paths}
The filters let different paths to the same fermion interfere. We keep this interference within each lift, using Cauchy--Schwarz only between windings. Read the link word from the output site toward the input. For $BH$ or $BF-I$ at lifted cell displacement $d$, group the terms by the initial $y,z$ runs of $B$. For prefix $i$ of signed lengths $u_i,v_i$ the word is
\[
 P_i=y^{u_i}z^{v_i}x^{d_x}y^{d_y-u_i}z^{-v_i}z^{d_z}.
\]
Use cell coordinates also for the primed sites, starting with attachment $(+++)$ and generating the others by even sign flips. Sum the scalar and imaginary Pauli coefficients into a real vector $a_i$ with separate entries for each input. For $BF-I$ include $-I$ in the empty prefix at $d=0$. After averaging over sites and the 24 orientations generated by axis permutations and even sign flips, the transported square differs from $\|\sum_i a_i\|^2$ by
\[
 -\sum_{i<j}(a_i\cdot a_j)\,h(P_iP_j^{-1}),\qquad
 h(P)=\frac1{15}\left\langle\|I-U_P\|_{F,\mathbf{10}\oplus\overline{\mathbf5}}^2\right\rangle .
\]
For each residue modulo 32 bound the square of the sum over lifts by the sum of their squares weighted by $q_d=\sum_{d'\equiv d}w_{d'}/w_d$. Any positive weights $w_d$ suffice. The support of $BF$ gives no distinct windings. For $H$ alone take $w_d$ equal to the norm of its coefficient vector, omitting zeros. For $BH$ we approximate the rms amplitude of each lift as follows, flooring $w_d$ at $10^{-30}$.

For the cubic rows let $A_{ij}$ count the plaquettes filling $P_iP_j^{-1}$. Use
\[
 w_d^2=\left\|\sum_i a_i\right\|^2+10^{-13}\sum_i\|a_i\|^2
 +.000625\sum_{i<j}\max(0,-a_i\cdot a_j)\,c(A_{ij}),\qquad
 c(A)=.4\begin{cases}.693&A=1,\\4A^2/9&\text{otherwise}.\end{cases}
\]
To estimate the area, follow prefix $i$ backwards and $j$ forwards, cancelling adjacent inverses. Absorb this word from the right into the ordered $xyz$ path to $d$, counting each perpendicular step crossed. Try both directions. Also try first sorting the word into each axis order by the same rule with its own endpoint as destination, then absorbing it. Keep the least count. Use these fillings for both lattices.

For the primed row use the rms norm of $\sum_i a_i e^{i\phi_i}$ over eight samples. Draw three standard normal arrays in $x,y,z$ order with NumPy PCG64, seed 25, shape $(139,139,9,8)$ in C order. Take cumulative sums along the corresponding axes and multiply by $\sqrt{.000625/10}$. On the centered grid, sum the changes of the corresponding arrays along the successive runs to obtain $\phi_i$, omitting the common $z^{d_z}$. The phases select weights only. No probability law for the vacuum links is assumed.

The constant parts of $(\alpha,\beta)$ rounded to six places are $(.732189,9.197528)$, $(.684918,9.871384)$ and $(.404315,.782274)$, respectively. Thus take $2^{20}\tau=295854,276205,753842$, close to $2^{20}\sqrt{\alpha/\beta}$. Use unrounded sums. Since $z^{d_z}$ cancels from each relative loop, sum its coefficients over $d_z$ first at fixed $(d_x,d_y)$. Collect equal loops across both terms, keeping signs and identifying words under translation, cyclic shift, reversal and the 24 orientations above.

\lead{Wilson loop fluctuations}
Long parallel transports could accumulate many small plaquette fluctuations coherently. For a loop filled by $A$ plaquettes, the elementary estimate is $h\le C_A A^2 g_0^2 m/15$ with $C_1=(4+\sqrt5)/3$, $C_{A\ge2}=4/3$. For one factor, maximize the difference of character deficits at a center element as above. For $A\ge2$, let $S_i=5-\operatorname{Re}\operatorname{tr}U_i$ for the transported plaquettes. If $\sum S_i\ge2.7$, the maximum chiral chord squared per color $(15+\sqrt5)/6$ suffices. Otherwise each principal logarithm is traceless since $|\theta|\le1/2+4(1-\cos\theta)/3$. The fractions $\theta_j^2/\sum_l\theta_l^2$ are each at most $4/5$, hence their squares sum to at most $.68$. Jensen's inequality for $(1-\cos\sqrt x)/x$ gives a length at most $f(S_i)=\arccos(1-.68S_i)/\sqrt{.68}$. The geodesic length of the product is then at most $A f(\overline S)$ by pairwise averaging. Indeed for $0<x<y$ with $x+y<2.7$, $f^\prime(x)>f^\prime(y)$ since $x+y<2/.68$. The chiral phases have four times the fundamental sum of squares. Concavity of $1-\cos(\min(\sqrt x,\pi))$ now gives the stated estimate.

The elementary estimate grows quadratically with area. We can also test the fluctuations of the loop itself against the electric energy. To do so, telescope the loop into plaquette differences by commuting perpendicular steps. In the written word choose the closest inverse pair, breaking ties by first occurrence, and move the earlier step to meet the later one. Repeat until empty. Divide by $A$ and include three cyclic orientations. The resulting map $L$ from $Z_r=U_r-I$ to normalized loop differences is contractive by counting incidences. On complex $5\times5$ matrices with the real Frobenius inner product take $N=L^\dagger H_\chi L$ with $H_\chi z=5z+z^\dagger-\operatorname{tr}(z^\dagger)I$. Including the three cyclic orientations in the loop average, the exterior-square identity gives $y=\frac{\langle(Z_r,NZ_r)\rangle}{Vg_0^2}=\frac{45 h}{A^2 g_0^2}$. Here the inner product sums real Frobenius products over plaquettes. Since $0\le N\le9$, using $\lambda_{\rm curl} J\Pi_g(I\mp sN)Z_r$ in the curl inequality gives
\[
 \frac{s\lambda_{\rm curl} b-\mathcal E_{\rm exc}}{\lambda_{\rm curl}^2s(2+9s)}\le y\le
 \frac{\mathcal E_{\rm exc}+s\lambda_{\rm curl} b}{\lambda_{\rm curl}^2s(2-9s)},\qquad
 b=\frac{\langle\operatorname{div}(J\Pi_g NZ_r)\rangle}{2V},\qquad 0<s<2/9 .
\]
The lower bound holds for all $s>0$. Evaluate $b$ as for the plaquette, differentiating every occurrence in the telescope. For derivatives of $J$, count the final prefix as internal and multiply the internal losses by 9 to allow for $N$. To sum many closing paths, an additive upper estimate of the filling area in the rms chord bound is half the sum, over steps, of the absolute transverse coordinates relative to the differentiated link's tail. Indeed, join each vertex to that tail by axis-ordered paths and average over the six orders.

For the extra trace term, contracting a derivative of the scalar trace costs the product of the two loop chords by generator completeness. For closing holonomy $W$ and terminal loop $P$ use $F=\operatorname{tr}W\operatorname{tr}(W^\dagger P)-\operatorname{tr}P/5$. With $b_U=\|I-U\|_F$, the identity $\|(\operatorname{tr}W)W^\dagger-5I\|_F^2=5(25-|\operatorname{tr}W|^2)\le25b_W^2$ gives the sharper terminal loss $24-\operatorname{Re} F\le2.4 b_P^2+5b_Pb_W+5b_W^2$. Using the 24 nonidentity products of powers of the clock and shift matrices as an orthogonal basis of traceless complex matrices expresses $F/24$ as an average of normalized traces in the pentagon of center values. Thus one can bound the real product with the scalar trace deficit by a linear combination of the two real deficits, checking only the 25 center pairs. For example the $1\times2$ rectangle gives $93.44445-227.94 g_0^2m\le b\le93.44447+236.83 g_0^2m$. For the fundamental chord replace $H_\chi$ by the identity and 9 by 1. In particular on a plaquette $y=m$ and $b\le57.174747+7.123816g_0^2m$, giving affine upper bounds for $m$ in terms of $\mathcal E_{\rm exc}$.

Use the elementary estimate for the cubic rows. For the primed row use both signs for $1\times j$ and $2\times j$ rectangles through $j=10,8$, respectively. Write an $r\times q$ rectangle as $x^ry^qx^{-r}y^{-q}$, interchanging $r,q$ for $1\times9$ and $1\times10$. For the fundamental chord on $r=1,2$ and $2\le q\le8$ also telescope $x^r y^q-y^q x^r$ by interchanging the first adjacent $xy$ at each step. The squared chord is unchanged by the common transport on the right. Include $x^a y^b x^{-a} z^c y^{-b}z^{-c}$ for $b=1$ and $1\le c\le\min(a,6,14-a)$, $1\le a\le10$, omitting $(2,2)$. For $b=2$ take $(a,c)=(8,5),(9,2\text{--}5),(10,2\text{--}3)$. Add $x^a y z x^{-a} y^{-1} z^{-1}$ for $1\le a\le3$ and $x^7 y z^2 y^{-1}x^{-7}z^{-2}$. Combine rectangles by the rms triangle inequality or the two-factor color estimate, commuting opposite runs together one axis at a time.

There is one more useful estimate when $\mathcal E_{\rm exc}$ is small. The part of $U-I$ normal to the Lie algebra has squared length $e(U)$ discarded by $\Pi_g$. Thus its plaquette mean is at most $g_0^2 \mathcal E_{\rm exc}/(3\lambda_{\rm curl}^2)$. Expanding $UW-I$ and using $\|U-I\|_4^2=2\|(U+U^\dagger)/2-I\|_F$ for the Schatten norm gives $e(UW)^{1/4}\le e(U)^{1/4}+e(W)^{1/4}$. Hence $15h\le4\langle\|U_P-I\|_F^2\rangle+5A^4g_0^2\mathcal E_{\rm exc}/(3\lambda_{\rm curl}^2)$ by the eigenvalues of $H_\chi$.

For the primed row choose the weights and $s$ at $\mathcal E_{\rm exc}=E_*=1.65$, retaining the affine bounds for all $\mathcal E_{\rm exc}$. First isolate $m$ in the upper estimate for the fundamental plaquette by moving the $m$ term of $b$ to the left. Minimize this upper estimate at $E_*$ and substitute the resulting affine bound for $m$ in the other divergence estimates. In each of the latter tests write $b_\pm$ for the upper and lower estimates of $b$ evaluated at $E_*$. With $c=9$ or 1 for the chiral or fundamental chord, the stationary choices for the upper and lower inequalities are
\[
 s_\pm=\frac{\sqrt{E_*^2+2E_*\lambda_{\rm curl} b_\pm/c}\mp E_*}
 {\lambda_{\rm curl} b_\pm}
\]
when $b_\pm>0$. Use zero for the lower estimate if $b_-\le0$. For a sum of rms chords use weighted Cauchy--Schwarz with weights proportional to their estimated rms values at $E_*$.

For each loop class try the smallest $A_{ij}$ over its occurrences and rectangle fillings starting at each run in each axis order. Match a run against the last unmatched opposite run on its axis, charging a rectangle for each intervening transverse run crossed by the matched part. Allow recursive splits along either side of a rectangle. For the sum over many rectangles we use a short integer calculation. In units of $6g_0^2$ for $h$, let $a+b\mathcal E_{\rm exc}$ be a rectangle bound. With $S=2^{16}$ store
\[
 w=1+\lfloor S\sqrt{a+bE_*}\rfloor,\qquad
 p=\lceil S^2a/w\rceil,\qquad q=\lceil S^2b/w\rceil .
\]
For a list add the triples componentwise and use $w(p+q\mathcal E_{\rm exc})/S^2$ with these sums. When the shorter side exceeds eight, add the triples for strips of width eight and the remainder. For the $25\,000$ classes largest in $A^2$ times the sum of absolute pair coefficients, also eliminate a least frequent axis first, trying each of its runs against the next opposite run and recursing. Keep the best upper and lower estimates at the chosen $\mathcal E_{\rm exc}$, including zero as a possible lower bound.

\lead{Combining the loops}
Bounding loops separately can lose cancellations since their transporters share paths. We can change which loops require upper bounds by appending vectors $z_i$ with $\sum_i z_i=0$ to the weighted path coefficients. This leaves the flat value fixed and increases the transported square by the nonnegative squared norm of the additional sum. We then choose the vectors to minimize the cost of bounding the individual loops.

Let $c_{ij}$ be the signed coefficient of $h(P_iP_j^{-1})$ from the pair in the energy estimate after summing over $d_z$, and $C_\nu$ its sum over pairs in loop class $\nu$ across all $(d_x,d_y)$. Use one auxiliary Gram matrix per $(d_x,d_y)$ within radius 16 in each coordinate for the cubic rows and 10 for the primed row. Keep all pairs in $C_\nu$. Minimize the sum over classes of
\[
 C'_\nu h_\nu^\pm,\qquad C'_\nu=C_\nu-\sum_{ij\to\nu}z_i\cdot z_j ,
\]
where $ij\to\nu$ counts unordered pairs in the auxiliary matrices. Use the upper bound $h_\nu^+$ for $C'_\nu\ge0$ and the lower $h_\nu^-$ otherwise, evaluated at $\mathcal E_{\rm exc}=1.65$ for the primed row. For cubic rows take $h_\nu^+$ equal to the elementary coefficient of $m$ and $h_\nu^-=0$.

To find the vectors by Douglas--Rachford splitting, rescale the paths according to their contributions. In each block set $s_i=\sum_{j\ne i}|c_{ij}|$, $r_i^4=\max(10^{-20},s_i^2/(\sum_j s_j+10^{-60}))$. For symmetric blocks $T$ define
\[
 (K T)_\nu=\sum_{ij\to\nu}r_i r_j T_{ij},\qquad
 S_\nu=\sum_{ij\to\nu}r_i^2 r_j^2,\qquad
 \lambda=\frac{\|\max(C,0)/\sqrt S\|_2}{\|h^+\sqrt S\|_2},
\]
with componentwise operations over $S_\nu h_\nu^+>0$. Start at $T=0$. Project each block on both sides onto $r^\perp$ and take its positive part $M$. For a pair of class $\nu$ set
\[
 Q_{ij}=r_i r_j\,\operatorname{clip}_{[\lambda h_\nu^-,\,\lambda h_\nu^+]}
 \frac{[C-K(2M-T)]_\nu}{S_\nu},\qquad T\ \leftarrow\ T+1.7(M-T+Q),
\]
where clipping restricts the argument to the indicated interval and $Q$ is symmetric with zero diagonal. After 4, 16 and 32 updates (64 in place of 32 for cubic rows), recompute $M=O\operatorname{diag}(d)O^T$ by orthogonal diagonalization with negative eigenvalues set to zero. Take the rows of $\operatorname{diag}(r)O\operatorname{diag}(\sqrt d)$ in binary64 precision. Treat these entries as exact dyadics and subtract the mean of the row vectors in each block to define $z_i$, so the vectors sum exactly to zero. Recompute $C'_\nu$ and sum the full affine bounds with these same vectors for both intercept and slope. Among the three choices and $z=0$ keep the smallest value at the stated evaluation point, or the smallest slope for the cubic rows. Each choice gives an upper estimate independent of convergence. Including the Fourier allowances, our numerical upper estimates per site are
\[
 116.782010301+.000004110m,\qquad
 117.018590449+.000000802m,\qquad 25.6112218+.0661919\mathcal E_{\rm exc} .
\]
The last estimate uses 81 transverse path prefixes and $2\,817\,969$ inequivalent loops. Denote these three upper estimates of the magnitudes of the hopping contributions by $e_i$. We allow one unit of slack in the total energy so the following fluctuation estimates apply also to states of mean energy through $E_0+1$. Combining the three contributions with the smoothed sign term gives
\[
 \frac{E_0}{V}\ge t+m-\frac{\langle p(U)\rangle}{V}-\sum_{i=1}^3 e_i-\frac1V ,
\]
where the averages and $t,m$ refer to the same state. Substituting $t=\mathcal E_{\rm exc}+u_e^2+\lambda_{\rm curl} Z-(\lambda_{\rm curl}^2+\lambda_{\rm curl} k)m$ and using $p(U)\le Vp_\infty+.041514$, we obtain, rounding outwards,
\[
 u_e^2+.9338081 \mathcal E_{\rm exc}+.00039290m\le764.80488987+E_0/V .
\]

\lead{Gauge fluctuations}
The trial state now limits the energy available for gauge fluctuations. Set $D=764.80488987-762.8897=1.91518987$, $\alpha=.9338081$ and $\beta=.00039290$. Then $m\le D/\beta<Z/k$. The curl inequality and $\alpha<1$ give
\[
 \left[(\lambda_{\rm curl}+k/2)\sqrt m-\frac{Z}{2\sqrt m}\right]^2
 \le \mathcal E_{\rm exc}\le \mathcal E_{\rm exc}+u_e^2\le (D-\beta m)/\alpha .
\]
The two roots give $21.90423<m<37.30871738$. At the smaller root the right side gives $\mathcal E_{\rm exc}+u_e^2<2.04172967$. For the lower bound on $t$ use $t\ge(Z-km)^2/(4m)$ at the larger root. Substitution in the expression for $t$ above gives the upper bounds. We find $21.88181<t<37.28664677$ and $t+m<59.19701276$. The mean squared fundamental plaquette chord per color is $g_0^2 m/15$ by Eq.~\eqref{eq:pr-H}, averaging over the three planes. These estimates allow individual plaquettes far from the identity. We next use the mean fluctuations to bound the effect of the paths in the source.

\subsection{Moments of the dressed source}\label{sec:prwave-packet}

The current test in Eq.~\eqref{eq:pw-static} requires a packet that is smooth on the lattice and has appreciable weight below $W$. We bound the distortion $b$ under symmetric shifts and the second spectral moment $m_2$ using the numerical vacuum energy estimates above. Here we use a vacuum eigenstate. Acting with the excitation energy thus gives a commutator with the source. It has two terms, one from hopping and one from the electric field acting on the transporters. Even hopping into the auxiliary bands must be included in the norm. We estimate the amplitudes and their interference separately.

\lead{The orbital of the static-charge probe}
We specify the smearing of Sec.~\ref{sec:prwave-current} so that we can estimate separately the effects of transporting the seed and of smoothing it. Use a product envelope whose one-axis factor $a_d$ is even and normalized by $\sum_d a_d^2=1$. For $|d|=0,\ldots,15$ take $a_d$ proportional to
\[
\begin{array}{rrrrrrrr}
1000000&991275&965522&923966&868536&801708&726311&645311\\
561601&477810&396148&318284&245281&177548&114831&56196 .
\end{array}
\]
Set all other coefficients to zero and construct the seed $K$ as in Sec.~\ref{sec:prwave-current}.

Average the covariant translates of $K$ over nonbacktracking walks, giving equal weight to lengths seven and eight and to all walks of each given length. In terms of the shifts and Laplacian of Sec.~\ref{sec:prwave-current}, this gives the unnormalized orbital
\[
 F_{\rm orb}=P(\Delta_{\rm lat})K,\qquad
 P(x)=\tfrac12(q_7+q_8)(1-x/3).
\]
The normalized walk polynomials obey
\[
 q_0(y)=1,\qquad q_1(y)=y,\qquad
 5q_{s+1}(y)=6yq_s(y)-q_{s-1}(y)\quad(s\ge1).
\]
The first step averages the six unit shifts. The subtraction removes the step retracing the preceding link, leaving five choices at each subsequent step. We use $u=F_{\rm orb}/\|F_{\rm orb}\|$ with the rms norm of Sec.~\ref{sec:prwave-current}.

\lead{Smearing in the gauge vacuum}
Translating the orbital by one site sweeps out strips of plaquettes. Even small fluxes could add coherently along a strip. We use the electric energy to constrain the wavelengths at which the magnetic fluctuations can be concentrated. Averaging the ordered axes is part of the probe and requires no cubic symmetry of the vacuum. Put $f=P^2$. Norms sum over outputs and average over root, input color, axis order and vacuum. Before the walk we seek $\|K\|^2\ge z$ and $\langle K,\Delta_{\rm lat} K\rangle/\|K\|^2\le c$.

Fundamental and conjugate transport give equal squared chords. Let $S$ translate a backward $i$-link field $e$ by one step in direction $j\ne i$, transporting both ends. For the link field of the configuration itself, $(S-1)e$ measures a plaquette chord. Write $d\omega$ for the spectral measure of $(S-1)e$ under $S$, with eigenvalue $e^{i\theta}$, averaged over ordered axes, sites, colors and vacuum and multiplied by $15/g_0^2$. Thus $\int d\omega=m$. In applying the curl estimate we average the test over permutations of the axes, as in the definition of $d\omega$. For either real cosine polynomial $w$ below the curl calculation gives $(t-u_e^2)+\int w^2 d\omega\ \ge\ Z_w-g_0^2m L_w$. Indeed replace the plaquette in the curl test by $[w(\arg S)(S-1)e]e^\dagger$ pointwise before projection onto the Lie algebra. Its squared contribution to the test is at most $\int w^2d\omega$.

Use the same nonbacktracking expansion for $J$ through length nine with coefficients in increasing order
\[
 (.416792295518670,-.041133629616285,.005451722867306,-.000657452050580,.000054944185324)/1.000000238759 .
\]
For $w=\sum_h w_h e^{ih\theta}$ the terminal holonomies are rectangles $(j^h,-i,j^{-h},i)$ with coefficients $w_{h-1}-w_h$. Use the preceding divergence rules, counting derivatives of the final transport prefix as internal. Each internal cost $10A$ acquires a factor $\sum_h|w_h|$ since consecutive rectangles differ by one plaquette. At a terminal contact close the path with the rectangular prefix and use $2.4h^2+6.929|h|A+5A^2$ for positive flat sign including all coefficients. These rules give the flat half-divergence $Z_w$ and the coefficient $L_w$ of the curvature correction.

To use these two tests we express the cost of a strip as an integral against $d\omega$. Let $p$ be the one-axis probability law given by the squared envelope. For a symmetric law $v$ put $h_v=1-\mathbb E_v\cos(d\theta)$, where $d$ is the displacement, and write $d_\theta=1-\cos\theta$. Here and below quotients at $\theta=0$ are defined by continuity. For a straight strip the averaged squared chord is the integral of $A_v=h_v/d_\theta$ against $(g_0^2/15)d\omega$, by factoring $S^d-1$. For two independent arms meeting at right angles use $B_v=(h_v+h_v^2/2)/d_\theta$ for each, bounding the cross term by the sum of squares of the mean changes.

The seed path splits one arm in two. For an arm of law $v$ split around an independent arm of law $w'$ use the combined coefficient
\[
 C(v,w')=\frac{h_v+3(\mathbb E_v a)^2+(\max h_{w'})\mathbb E_v(b_1^2+b_2^2)+h_{w'}+h_{w'}^2/3}{d_\theta}.
\]
For $l=\lfloor |d|/2\rfloor$, $r=|d|-l$ and $d_j'=1-\cos(j\theta)$ take $a=(d_l'+d_r')/2,\  b_1=(r d_l'/l+l d_r'/r)/2,\  b_2=(r\sin(l\theta)-l\sin(r\theta))/(2\sqrt{lr})$, setting $b_1=b_2=0$ for $lr=0$. To see the estimate let $Y,Z'$ translate the link field along the two arms and set $H=h_{w'}(\arg Z')$. Half the squared chord comes from averaging $1-\operatorname{Re}[Y^l(1-H)Y^r]$ over signs and halves. Expanding the cosine factors about one gives the cross term $-\mathbb E_v(a)H-H\mathbb E_v(a)$, bounded above by $3(\mathbb E_v a)^2+H^2/3$. Completing squares in the remaining cosine and sine products gives the $b_1,b_2$ terms, using $0\le H\le\max h_{w'}$.

Write $o(v)$ for the probability of odd displacement and $p_{1/2}$ for the law of the rounded half displacement. For the three successive axes of the seed let $v,w',s$ be their displacement laws. The loss of squared norm from averaging roundings is bounded using
$\mathcal L(v,w',s)=[o(v)C(w',s)+o(w')A_s]/4$
by the binary variance formula. Changing the first rounding moves one step across a split strip, changing the second across a straight strip.

To bound the gradient energy, let $d_*$ and $\bar d$ be the maximum and $p$-mean of the scalar one-axis Laplacian divided pointwise by the envelope on its support. Reweight $p$ by the difference of $d_*$ and this quotient and normalize to get $p'$. For the excess of $\langle K,\Delta_{\rm lat} K\rangle-3d_*\|K\|^2$ over $3(\bar d-d_*)$ use
\[
 \mathcal E=(d_*-\bar d)\sum_{\rm distinct}\mathcal L(p',p,p)
 +\frac{1-\bar d}2\left[\frac{C(p,p)+B_p}4+3B_{p_{1/2}}\right] .
\]
Indeed with $a_d$ now denoting the product envelope at displacement vector $d$ and $M_d$ the averaged transport, expansion of the gradient square gives
\[
 \langle K,\Delta_{\rm lat} K\rangle=\sum_d a_d(\Delta_{\rm free}a)_d\|M_d\|^2+
 \tfrac12\sum_{d,i}a_d a_{d+\mathbf e_i}\|T_i M_d-M_{d+\mathbf e_i}\|^2.
\]
Here $T_i$ appends the step and $\Delta_{\rm free}$ uses identity links. In the first term subtract $3d_*\|K\|^2$ before estimating the effect of rounding. This gives the three placements of $p'$ above.

The bracket in $\mathcal E$ estimates the second term. Each axis contributes a factor $\sum_d a_d a_{d+\mathbf e_i}=1-\bar d$. On an $x$ step one rounding agrees exactly, leaving half the amplitude across the split strip. For a $y$ step both paths cross the final half $x$ arm but only one crosses the $z$ arm. Make this comparison from the endpoint with even $y$ displacement $m$. For the reverse comparison transport both terms to the other endpoint and reverse the sign, preserving the norm. After removing common transports the difference for the positive step is $(X^i-1)e-\tfrac12Y^{-m/2}(Z^{-r}-1)e$, where $X,Y,Z$ shift both ends of the $y$ link ($Ye=e$) and $i$ is the rounded half $x$ displacement. Independence of $i,r$ bounds the cross term by the squared norms of the mean changes. A $z$ step crosses both outer half arms. Thus the three steps contribute $C(p,p)/4$, $B_{p_{1/2}}+B_p/4$ and $2B_{p_{1/2}}$, respectively.

One may use $\max h_p\le1.00107567$ and $\max h_{p'}\le1.51538944$, bounding the cosine polynomials on $0\le d_\theta\le2$. For $\mathcal L(p,p,p),\mathcal E$ respectively, verify the polynomial inequalities $\mathcal L,\mathcal E\le .0001+\beta(1-w^2)$ separately on $0\le d_\theta\le2$, for instance by bisecting Bernstein coefficients. Use $\beta=9.99890011,20.3029745$ and the following cosine coefficients starting at order zero, in units of $10^{-8}$,
\[
\setlength{\arraycolsep}{2.5pt}\begin{array}{rrrrrrrrrr}
84930439&-20947068&-14136884&-9393400&-6265875&-4218725&-2822258&-1793246&-994244&-383112\\
79589265&-26083599&-15311335&-8280778&-4206587&-2083911&-1054208&-541501&-247748&-73833 .
\end{array}
\]
We obtain $(Z_w,L_w)\simeq(50.731231,12.160635),(48.237155,10.184381)$. With $t-u_e^2+m\le59.197013$ the two integrals including $g_0^2/15$ are bounded by $(g_0^2/15)[.0001m+\beta(59.197013-Z_w+g_0^2mL_w)]$, giving $.00056737259,.00148861930$.

For the $\mathbf{10}$ multiply individual squared chords per color by at most $\rho=2.618035$. Indeed for a random ordering $\lambda_1,\ldots,\lambda_5$ of the eigenvalues of a fundamental holonomy set $s_0=1$, $s_j=\lambda_1\cdots\lambda_j$. Since $s_5=1$ this sequence extends periodically. Averaging $s_{j+k}\bar s_j$ over $j$ and order gives the normalized character of the $k$th exterior power for $k=1,2$. Fourier expansion in $j$ therefore gives the same nonnegative weights on the five center elements for both chords. Their largest squared-chord ratio is $(3+\sqrt5)/2$.

On the $y$ step compare paths individually before averaging. Dropping the subtracted variance adds $(1-\bar d)A_p/8\le\mathcal E/2$ in the fundamental. Thus multiply the first integral by $\rho$ and the second by $1.5\rho$. Subtract the resulting norm loss from unity to get $z$. Adding the excess to $3(\bar d-d_*)$ gives a negative upper bound, so we may divide by the upper norm estimate $\|K\|^2\le1$ before restoring $3d_*$. With $3\bar d=.015980364\ldots$ and $3d_*=.026175$ we find
\[
\begin{array}{c|ccc}
 & z & c & N=z f(c)\ \text{(rounded down)}\\ \hline
 \overline{\mathbf5}&.999432627&.017468984&.88247687\\
 \mathbf{10}&.998514598&.021826251&.85452420
\end{array}
\]
On $[0,6]$ polynomial subdivision verifies that $f$ lies above its decreasing tangent at $c$, that $(x-c)[f(x)-f(c)]\le0$ and that $xf(x)\le.06$. Before testing signs in the Bernstein basis divide the gap above the tangent by $(x-c)^2$ and $f(c)-f(x)$ by $x-c$. This removes interior zeros at $c$. Thus $\|F_{\rm orb}\|^2\ge N$, $\langle u,\Delta_{\rm lat} u\rangle\le c$ and $\|\Delta_{\rm lat} u\|^2\le.06c/N$. At fixed links and seed order regard $u$ as a matrix from the direct sum of the root color spaces to the site color spaces. The product envelope $a$ bounds both the row and column sums of block norms by $\|a\|_1$ before normalization, since each walk translates the envelope with unitary transports. Thus $\|u\|_{\rm op}\le\|a\|_1/\sqrt N<126$.

For $b$ we need to separate the three axial differences. Since the shifts need not commute, we control their cross terms plaquette by plaquette. Let $D_{\rm pl}$ be the graph Laplacian on a plaquette. In a flux eigenchannel of angle $\theta$ its eigenvalues are $2-2\cos(\theta/4+j\pi/2)$, $0\le j<4$. Each satisfies $D_{\rm pl}(D_{\rm pl}-2+\eta)\ge-|1-e^{i\theta}|^2/(8\eta)$ for $\eta=.08$. Indeed with $x=\cos(\theta/4+j\pi/2)$ the difference between the two sides is $2(1-x)[\eta-2x+x^2(1+x)/\eta]\ge0$. Each edge Laplacian squares to twice itself. Hence the unshifted product $D_{\rm pl}(D_{\rm pl}-2)$ gives the anticommutator of horizontal and vertical edge Laplacians. Summing over squares and dividing by four gives the corresponding lattice anticommutators. The scalar envelope after walk averaging has squared sum at most one over translated roots. Hence with $\rho=1$ for the $\overline{\mathbf5}$, $b^2=\sum_i\|\Delta_i u\|^2\le .06c/N+2\eta c+3\rho g_0^2m/(120\eta N)$, giving $b\le.07284,.09273$ respectively. Here the anticommutation relations equate the norm of the source $\Phi(\Delta_i u)$ with that of its orbital.

\lead{Hopping out of the light orbital}
A small overlap with a heavy band can dominate the second moment. We seek a quadratic polynomial in $\Delta_{\rm lat}$ bounding the squared hopping amplitude, so we can use the two moments just estimated. We therefore bound hopping out of the smeared orbital into each field separately. Only the $\mathrm L$ column of $\mathcal W_U[D]$ contributes to the matter commutator. By anticommutation the particle and hole norms squared sum to the squared column norm on the packet. The $\mathrm L,\mathrm L',\mathrm R$ outputs add in quadrature, as do Pauli components after the spin average.

The three covariant shifts need not commute, so we keep the order of their spectral projectors. For each path order evaluate the hopping symbol on the spectra of the three shifts, multiplying spectral projectors in that order. This is immediate for each Fourier harmonic, including windings. On the primed attachment $\eta$ of Sec.~\ref{sec:practical} the coefficient of $\sigma_i$ is $\tfrac12 e^{ik\cdot\eta/4}(\varepsilon(r)k_i/r-\sin k_i)\sin\theta\cos\theta$, with $r=|k|$. Use the continuous limit at zero and $\theta=\pi/2$ for $r\ge1.2$. The phases act unitarily on the three separate shifts. Set them aside before discretizing.

We replace the continuous symbols by tables on a finite grid. Positive interpolation weights will allow us to transfer a norm bound on the table to the physical shifts. Use grid angles $x=2\pi j/256$ and positive interpolation weights at spectral angle $\phi$, $w_x(\phi)=\frac1{256}\left|\sum_{l=1}^{177} \sqrt{\frac2{178}}\sin\frac{\pi l}{178}\,e^{il(\phi-x)}\right|^2$. Write $\kappa_d$ for the autocorrelation of the sine coefficients at lag $d$. Fourier transform each scalar component on the $256^3$ grid and retain displacements $|d|_\infty\le79$. Divide each coefficient by $\prod_i\kappa_{d_i}$ before transforming back to the table $h_{xyz}$. Interpolation recovers the retained polynomial since $256-79=177$. The weights sum to one. Regard them as compressed orthogonal projections by adjoining a separate space for each axis. Explicitly, on one axis the map $\psi\mapsto(\sqrt{w_x}\psi)_x$ is an isometry. Equivalently one can use a unitary extension with the auxiliary space initially in a fixed state. Since each axis appears once, taking this matrix element on each auxiliary space gives the ordered product of the weights.

For either spin-dependent output we bound the squared amplitude by a sum of three single-axis functions. Denote the angles in order of multiplication by $x,y,z$, with $z$ acting first. Use the 129 angles from zero to $\pi$ and restore odd signs along the Pauli axis. Approximate $h_{xyz}$ by $\ell_x+(v_y)_x+(Z_y)_{xz}$. For $\mathrm L$ start from $h_{x00}$, $h_{xy0}-h_{x00}$ and $h_{xyz}-h_{xy0}$, respectively. Terms independent of the odd axis vanish by parity. For $\mathrm L'$ put the whole table in $Z$. Find real symmetric matrices $A,B$ common to all slices and scalars $b_x,c_y$ satisfying
\[
 \begin{pmatrix}1-A_{xx}&\ell_x\\\ell_x&b_x\end{pmatrix}\succeq0,\qquad
 \begin{pmatrix}A&v_y&Z_y\\v_y^t&c_y&0\\Z_y^t&0&B\end{pmatrix}\succeq0 .
\]
The bound is $b_x+c_y+B_{zz}$, each term evaluated on its own shift. Indeed the second inequality factors $[v_y,Z_y]$ through a contraction between $\operatorname{diag}(\sqrt{c_y},\sqrt B)$ and $\sqrt A$. The first combines its output with $\ell_x$ by a row of norm at most one. To see the single-axis costs, split an input $\psi$ into $\psi$ and the list of its $z$ projections. Applying $\sqrt B$ to the list costs $\sum_z B_{zz}\|\Pi_z\psi\|^2$ in squared norm by orthogonality. The middle projection at $y$ acts on both parts, giving cost $c_y\|\Pi_y\psi\|^2$ on the first. Sum over $y$ before projecting the output at $x$. Here $\Pi$ denotes the corresponding grid projection.

For $\mathrm L$, include the nearest sine and sum the functions $b_x+c_x+B_{xx}$ over the three positions of the Pauli axis. Averaging over path orders by convexity gives the mean of this sum over the physical axes. Including the errors below gives an upper envelope $\min(12.64229,.00019442+6.43286(1-\cos x))$. Interpolation replaces $\cos x$ by $\kappa_1\cos\phi$, giving $.001197+2.143953\Delta_{\rm lat}$. For $\mathrm L'$ set $b_x=c_y=0$. Restoring the phase multiplies the row, middle contraction and column by unitary factors on their respective shifts, preserving the bound of $.01394$ per component and attachment.

\lead{Hopping into the Dirac partner}
For the scalar $\mathrm R$ output we keep interference between path orders. This lets us use the bound on $\|\Delta_{\rm lat}u\|^2$, which includes cross terms between different axes. Its symbol $\mu\sin\theta$ is symmetric and even in each axis. For arbitrary vectors $u,w$ take real inner products, averaging over axis permutations by direct sum. Write $\Pi^X_x,\Pi^Y_y,\Pi^Z_z$ for the three sets of projections, now combining opposite angles by evenness, with $*$ denoting the identity. For fixed $y$ form the two lists $\Pi^Y_y\Pi^X_x(u,w)$ and $\Pi^Y_y\Pi^Z_x(u,w)$. Their diagonal Gram blocks agree, say $R_y$, and the cross block $S_y$ is symmetric. Use $R_y\pm S_y\succeq0$, equality of the lists at $*$ and the identities $\sum_y R_y[x,z]=\delta_{xz} R_x[*,*],\  \sum_y S_y[x,z]=R_z[x,*]$. Here entries are two by two, with $x,z$ ordinary grid angles and the $*$ vectors given by summation over the corresponding angle. The second identity exchanges the last two axes after summing over $y$.

Put $a(x)=1-\cos x/\kappa_1$. On the enlarged space let $D_2$ be the squared norm on $u$ of the sum of the three axial operators with grid values $a(x)$. The sum compresses to $\Delta_{\rm lat}$ since interpolation multiplies the first harmonic by $\kappa_1$. Compute $D_2$ by summing over $y$ the squared norm in $(R_y+S_y)/2$ of the coefficients $2a(x)$ on the $u$ entries plus $a(y)$ on $*$. For the compressed table $\widetilde h$ described below, our numerical semidefinite estimate is
\[
 2\sum_{xyz} \widetilde h_{xyz}S_y[xw,zu]-\|w\|^2
 \le .01634262\|u\|^2+24.2562405 D_2 .
\]
Maximizing over $w$ bounds the squared output. The excess of $D_2$ over $\|\Delta_{\rm lat} u\|^2$ is the sum of the three interpolation variances
$(1+\kappa_2\cos 2\phi)/(2\kappa_1^2)-\cos^2\phi$ averaged on $u$. Using $\sin^2\phi\le2(1-\cos\phi)$ gives the polynomial $r(x)=.016470+.014946x+24.256241x^2$ in $\Delta_{\rm lat}$.

\lead{Reducing the numerical hopping tests}
To bound the hopping amplitude it suffices to find feasible matrices. We keep all $n=129$ middle angles, compress the two outer axes separately and charge the residual to the amplitude. For a residual slice at $y$ the two lists $(\Pi^Y_y\Pi^X_x w)_x$ and $(\Pi^Y_y\Pi^Z_z u)_z$ have total squared norms $\|w\|^2$ and $\|u\|^2$ summed over $y$. Thus by Cauchy--Schwarz the largest Frobenius norm of a slice bounds the compression error.

For $\mathrm L$ include the nearest-neighbor term $-\sin x/\kappa_1$ in the table when the Pauli axis comes first, permuting for the other positions. Divide the three successive differences by $d(t)=2\sin(t/2)$, with $t=x,y,z$ respectively. At zero set the quotient $g(0)$ to zero for an even numerator and to $2g(2\pi/256)-g(4\pi/256)$ for an odd one. Form the $x$ basis from the horizontal concatenation of the divided arrays weighted by $n,\sqrt n,1$, with $x$ indexing rows and all other indices indexing columns. For $z$ use the last array alone. For $\mathrm L',\mathrm R$ unfold the full table along each outer axis.

Use 14, 16 and 24 columns for $\mathrm L,\mathrm L',\mathrm R$, respectively. Start with the constant, and for $\mathrm R$ also $a$. Project their span out of the unfolded array and complete with its leading left singular vectors. For spin outputs use the unit constant vector. Scale each added singular vector $j$ by $\max(10^{-12},s_j^2/s_1^2)^{.09}$ in terms of the singular values, then scale the whole basis to maximum row norm one. For $\mathrm R$ use the same basis $\varphi$ on both axes with $\varphi_0=1$, $\varphi_1=a$. Subtract the value at angle zero from each remaining column and divide by its maximum absolute value. Fit the tables by least squares in the specified bases, separately at each middle angle.

\lead{Constructing the spin bounds}
For $\mathrm L$ the division by $d$ makes each cost vanish at least quadratically at zero. Write $U,V$ for the two basis matrices and $Up,Ut_y,UH_yV^t$ for the fits to the divided differences. With $D=\operatorname{diag}(d)$ the restored terms are $DUp,d(y)Ut_y,UH_yV^tD$. For $\mathrm L'$ use just $UH_yV^t$. For the search form the affine family
\[
 M_y=\begin{pmatrix}
 A_0&p&t_y&H_y\\ p^t&b_0&0&0\\ t_y^t&0&c_0&0\\ H_y^t&0&0&B_0
 \end{pmatrix},\quad
 l=\operatorname{diag}(UA_0U^t),\quad r=\operatorname{diag}(VB_0V^t),
\]
where the diagonal blocks are real symmetric and common to all $y$. Omit the two scalar blocks for $\mathrm L'$. In the product of the $n$ matrix spaces and two vector spaces use the sum of squared Frobenius and Euclidean distances.

Starting with $Q=0$, project $Q$ by linear least squares onto this affine family to get $Y=((M_y),l,r)$. Modify the reflection $2Y-Q$ in two steps to get $T$.
\begin{itemize}
\item For $\mathrm L$ subtract $25/n$ from both scalar diagonals of each reflected matrix. For either output take the positive part of each resulting matrix.
\item Clip the reflected vectors from above, separately for $\mathrm L$ and as one concatenated vector for $\mathrm L'$. Choose each threshold so that the sum removed is 25 for $\mathrm L$ or 4 for $\mathrm L'$.
\end{itemize}
Update $Q\leftarrow Q+1.7(T-Y)$. Use 250 iterations for $\mathrm L$, 100 for $\mathrm L'$. At each multiple of 25 use a copy of that iteration's $Y$ and add $[10^{-7}+\max(0,-\min_y\lambda_{\min}(M_y))]I$ to every $M_y$. Recompute $l,r$ and keep the smallest $\max(l)[b_0+c_0+\max(r)]$, omitting absent terms.

For $\mathrm L$ put $s=\max(l)+10^{-7}$. Taking the Schur complement of $b_0$ gives the earlier two inequalities with
\[
 A=U(A_0-pp^t/b_0)U^t/s,\qquad B=sDVB_0V^tD,\qquad
 b_x=sb_0 d(x)^2,\qquad c_y=sc_0 d(y)^2 .
\]
For $\mathrm L'$ the norm before errors is bounded by $\sqrt{\max(l)\max(r)}$. The estimate with the Pauli axis first also covers the last position by taking the adjoint in reverse order.

\lead{Constructing the scalar bound}
For $\mathrm R$ we can keep the interference between all six path orders even after compressing the outer axes. Let $H_y$ be the symmetrized least-squares fit in $\varphi$, so the fitted slice is $\varphi H_y\varphi^t$. In the Gram lists replace outer projections by $\sum_x\varphi_i(x)\Pi_x$, writing $R_y,S_y$ now for the reduced blocks. Put $M_y^\pm=(R_y\pm S_y)/2$. Omit the two rows and columns for the constant in the minus block, extending by zeros when forming $R_y,S_y$. In these coordinates the identities to use are
\[
 \begin{aligned}
 \sum_y\big(R_y[i,j]-\varphi_i(y)\varphi_j(y)R_y[0,0]\big)&=0\quad(i,j>0),\\
 \sum_y\big(S_y[i,j]-\varphi_j(y)R_y[i,0]\big)&=0\quad(j>0).
 \end{aligned}
\]
Each entry is a two-by-two block in $u,w$. Use the lower triangle of the first full symmetric matrix and all entries of the second, giving $1081+2208$ multipliers.

Add these identities with real multipliers to
\[
 \alpha\|u\|^2+\beta\|w\|^2+\eta D_2
 -\sum_{yij}(H_y)_{ij} S_y[iw,ju] .
\]
Here the squared norms are the diagonal of $\sum_y R_y[0,0]$ and $D_2=\sum_y\|2e_{1u}+\varphi_1(y)e_{0u}\|_{M_y^+}^2$ for coordinate vectors $e$. Collect symmetric coefficient matrices $G_y^\pm$ in the trace inner product on $M_y^\pm$. Their positivity gives the squared output estimate $4\beta(\alpha\|u\|^2+\eta D_2)$ by optimizing the scale of $w$. For the packet and for unrestricted inputs respectively take
\[
 2^{44}(\alpha,\beta,\eta)=
 \begin{cases}
 (763203692148,1656763838996,1132772008300711),\\
 (1005137590484044,1707496479371,0).
 \end{cases}
\]

We generate the multipliers with these coefficients fixed. For the packet improve the conditioning by congruence, $G\mapsto T^tGT$. In each block take $T$ equal to the identity except for
\[
 T_{iu,iu}=.45\quad(i\ge2),\qquad
 T^+_{1u,1u}=.0135,\quad T^+_{1u,0u}=-\varphi_1(y)/2,\quad T^-_{1u,1u}=.12 .
\]
For unrestricted inputs take $T=I$. Stack the transformed matrices minus $10^{-6}I$ as $Lx-b$, where $x$ is the vector of multipliers. Use the Frobenius metric, counting off-diagonal squares twice. Starting at $x_0=(L^tL)^{-1}L^tb$, minimize
\[
 \tfrac12\|(Lx-b)_-\|_F^2,\qquad
 x=x_0+C^{-t}z,\qquad CC^t=L^tL
\]
in $z$ by limited-memory BFGS, with $C$ lower triangular. The subscript $-$ retains the negative eigenvalues of each block and sets the others to zero. Thus the gradient is $C^{-1}L^t(Lx-b)_-$. Use SciPy L-BFGS-B from $z=0$ with 60 correction pairs, function tolerance $10^{-25}$ and gradient tolerance $10^{-16}$. Stop when every transformed matrix before the subtraction has smallest eigenvalue above $5\times10^{-7}$.

\lead{Checking the numerical estimates}
We check positivity directly after rounding. Use the nearest multiple of $2^{-44}$, breaking ties to even. For $\mathrm L$ round $U,DV,d,Up,t_y,H_y$ and the rescaled coefficients $(A_0-pp^t/b_0)/s,sB_0,sb_0,sc_0$ separately. For $\mathrm L'$ round $U,V,H_y,A_0,B_0$ without rescaling. Symmetrize by averaging opposite entries and rounding down to the mesh. For $\mathrm R$ round $\varphi,H_y$ before the multiplier search. Afterwards write the first set of multipliers as a symmetric trace coefficient matrix, halving the off-diagonal coefficients, then round both sets. The error below $10^{-12}$ in $\varphi_1$ changes $D_2$ by at most $44\times10^{-12}\|u\|^2$ since the sum of the three axial costs has norm below seven.

Test the two-by-two spin matrices by their diagonals and determinants, factoring out $d(x)$ from the second row and column. In the larger spin test use the reduced blocks with $p$ eliminated, before restoring the $d$ factors. For $M$ equal to any such matrix or to a scalar coefficient matrix $G_y^\pm$ before congruence, round a Cholesky factor of $M-2\times10^{-10}I$ to the same mesh. Subtract its product with its transpose from the original matrix. In exact arithmetic on these dyadics check that each diagonal entry exceeds the absolute off-diagonal row sum. The table gives lower estimates of the smallest such difference and upper estimates of the largest slice error after rounding, the Fourier error, and their sum. For spin the subscript denotes the position of the Pauli axis.
\[
\begin{array}{c|cccc}
 &\text{diagonal margin}&\text{slice}&\text{Fourier}&\text{total amplitude error}\\ \hline
 \mathrm L_x &1.9\,10^{-10}&.000023198&.0004248427&.000448041\\
 \mathrm L_y &1.9\,10^{-10}&.000020507&.0004248427&.000445350\\
 \mathrm L_z &1.9\,10^{-10}&.000018462&.0004248427&.000443316\\
 \mathrm L'_x&1.9\,10^{-10}&.000024247&.000474&.000498247\\
 \mathrm L'_y&1.9\,10^{-10}&.000028814&.000474&.000502814\\
 \mathrm R\ (\text{packet})&1.8\,10^{-10}&.0001742&.0010212&.001196\\
 \mathrm R\ (\text{unrestricted})&1.8\,10^{-10}&.0001742&.0013857&.00156
\end{array}
\]
For $\mathrm L$ with total amplitude error $s$ replace each squared estimate $p$ by $(1+s/.145)p+s(.145+s)$ before summing over the three positions. For $\mathrm L'$ the first and middle positions give norms below $.01344163,.01341658$ before errors.

For $\mathrm L,\mathrm L'$ we use Fourier errors $.0004248427,.000474$ respectively. Add the absolute discarded coefficients and twice the tail beyond radius 127 to allow aliasing. Estimate the latter by Cauchy--Schwarz with weight $\sum_i d_i^8$, using Parseval on fourth derivatives. For $\mathrm L$ remove the nearest sine before this step. The weighted squared sums per component are below $916.426/3$ and $3948.451/12$, respectively.

For $\mathrm R$ compare the retained taps of $\mu(1-\sin\theta)$ to the full $1024^3$ transform of this function. Hops from a given site with different displacement residues modulo 32 end at distinct sites. Thus for the normalized Frobenius error sum absolute differences within each residue and take the Euclidean norm over residues. For the error on the packet use $\|\delta H u\|_F\le\|\delta H\|_F\|u\|_{\rm op}$ with $\|u\|_{\rm op}\le126$ before vacuum averaging. For the tail from 512 the reciprocal weight sum per residue is at most $24(1+16/512)^8/(5\cdot32^3\cdot496^5)$ by enclosing each point in a cube of side 32. The weighted squared sum for $\mu(1-\sin\theta)$ is below $157321$. The remaining $\mu$ is analytic for $|\operatorname{Im}k_i|\le.6$, with coefficients below $4e^{-.6|d|_1}$. For unrestricted inputs use absolute sums over all displacements, replacing the residue spacing 32 by one and the half-spacing 16 by $1/2$. In the packet estimate the finite difference, remaining tail and transform rounding cost at most $(126/74)(.000443889,.000146657,.000004612)$, respectively. For unrestricted inputs they cost at most $(.001071719,.000294866,.000011281)$. Add $.000007810$ for grid rounding and $2\times10^{-18}$ for the analytic tail in either case.

For the interference estimate we use the scalar bound with $\eta=0$, giving $22.183$ in place of $.01634262$ and no $D_2$ term. Including the amplitude error gives $[12.64229+(\sqrt{22.183}+.00156)^2+12(.01394)^2]^{1/2}<5.903011$ for the rms amplitude into all three outputs.

For our packet put $e=.001196$. Using $(\sqrt r+e)^2\le(1+e/.16)r+e(.16+e)$, we estimate the hopping contribution to $m_2$ by $\langle u,q(\Delta_{\rm lat})u\rangle$ with $q(x)=.001197+2.143953x+12(.01394)^2+(1+e/.16)r(x)+e(.16+e)$.

\lead{Electric response of the source}
The transporters in the unnormalized $F_{\rm orb}$ excite the electric field even for a static charge. For Haar derivatives $\partial_a$ in a real orthonormal link frame and a multiplication operator $h$, $[H_E,h]=-g_0^2{\cal L}(\nabla h),\  {\cal L}(A)=A\cdot\nabla+\tfrac12\operatorname{div} A$. The commutator contains a derivative on the vacuum as well as the Laplacian of the transporter.

Two derivative bounds enter because derivatives can either act on the transporter alone or contract with a derivative of the vacuum. Put $F_0=F_{\rm orb}$ and $F_j=(\partial_{a_j}\cdots\partial_{a_1}F_{\rm orb})_{a_1\ldots a_j}$. Sum the squared norms over ordered lists of indices, retaining all orders even on the same link. Bound $\|F_j\|^2$ by $L_j$, including the same bound for the squared norm of the link Laplacian of $F_{j-2}$ for $j\ge2$. For any tangent vector $v$, possibly with spectator indices, bound $\|\partial_v F_j\|^2$ by $R_j |v|^2/(10V)$.

To obtain initial bounds draw the displacement with the squared envelope, then the roundings and the walk. Let $l$ be the total length and $s=\sum_e n_e^2$ with $n_e$ the number of visits to each unoriented link. For $\overline{\mathbf5},\mathbf{10}$ with Casimir $C_r=12/5,18/5$ respectively and $\zeta=C_r/(12/5)$ use
\[
 L_j=\mathbb E(C_r s)^j,\qquad R_j=\zeta\,\mathbb E[(C_r s)^j l^2/3] .
\]
Overestimate $s$ by counting every walk edge in the closed octant containing the seed path relative to its tip as overlapping that path. Enumerating the walks gives $L_2/\zeta^2\simeq3465.48$, $R_1/\zeta^2\simeq8624.26$.

These path counts give bounds at fixed links after the averages over root, input color and order of the seed axes. Thus $v$ may itself depend on the gauge field, as it does when a derivative acts on the vacuum. At fixed walk distinct displacements have distinct endpoints. Average by convexity. Each free generator sum gives $C_r$ in squared norm, and contracting two insertions in a Laplacian costs $C_r$ in norm by Cauchy--Schwarz. A directional insertion has squared norm $C_r|v_e|^2/24$ per color. Sum the $l$ choices in norm, then average over translations and axes.

For $L_1/C_r$ sum over endpoints and links the square of the total path amplitude through that link to that endpoint, counting visits and dropping signs. The seed--seed and twice the seed--walk terms give $2.059987$ and $.116117$. For walk--walk start backwards from the endpoint. Sum the squared mean visits per link, bounding overlaps of translated envelopes by one. This adds $.349216$. Thus $L_1\le6.060766\,\zeta$ using unrounded sums. By translation and axis averaging a specified link contributes at most $L_j/(3V)$ for a marked derivative in $F_j$.

For $R_0$ we can do better by retaining signs within each path. We first bound the change of a state under the mean walk, then apply this bound to the derivative of a transporter. For arbitrary unitary steps $U_i$ put $D=\sum_i(1-\operatorname{Re}U_i)$ and let $W_K$ be the mean seed word with squared envelope weights. Split each displacement into nearest halves, including the central axis. Both arms from the endpoints to the split have the same mean $B=B_3 B_2 B_1$, with $B_i$ the characteristic function $H$ of the rounded half displacement applied to $\arg U_i$. In any unit vector $\psi$,
\[
 \langle1-W_K\rangle\le 2(1-\|B\psi\|^2)
 \le8\sum_i\langle(1-B_i)/(1+B_i)\rangle\le26.11\langle D\rangle .
\]
Bound the mean squared difference of the two arms by four times their common variance. For the second inequality set $\psi_0=\psi$, $\psi_i=B_i\psi_{i-1}$ and telescope $\langle\psi,\psi-B\psi\rangle$. By Cauchy--Schwarz its squared modulus is at most
\[
 \sum_i\left\langle\frac{1-B_i}{1+B_i}\right\rangle
 \sum_i\left(\|\psi_{i-1}\|^2-\|\psi_i\|^2\right).
\]
Use $1-\|B\psi\|^2\le2\operatorname{Re}\langle\psi,\psi-B\psi\rangle$. Check $8(1-H)\le26.11(1+H)(1-\cos\theta)$ by polynomial subdivision. Taking all steps to be the same phase and using $1-\cos(j\theta)\le j^2(1-\cos\theta)$ gives $1-P(D)\le-P'(0)D$ by spectral calculus. Reversing the word and inverting every step leaves the seed law invariant, so $0\le1-W_K=\sqrt D\,A\sqrt D$ with $0\le A\le26.11$. Since $P(D)$ commutes with $\sqrt D$ and is contractive, $\|\operatorname{Re}(P(D)A)\|\le26.11$. This gives $1-\operatorname{Re}(P(D)W_K)\le29.651669 D$.

A step acts on matrix fields by translation and adjoint transport followed by addition of its own angular velocity. The displacement of zero under a word gives the derivative of the path times its inverse. These affine isometries act unitarily on vectors labelled by fields $x$ with inner products $\exp(-\lambda\|x-y\|^2)$ for $\lambda>0$. Positivity follows by expanding the exponential of the cross term. Evaluate the inequality in the vector labelled by zero and differentiate at $\lambda=0$. This gives $R_0=29.651669\,\zeta$.

\lead{The electric commutator}
For hopping, adding particle and hole probabilities removed the dependence on occupations. For the electric field the coefficients are differential operators. Their commutator leaves a fermion bilinear, which we bound recursively. Let $s_j$ be the combined rms norm of both branches for the electric commutator on $F_j$, omitting $g_0^2$. Put $h_j=\sqrt{R_jt/(5g_0^2)}$, $b_j=\sqrt{L_{j+2}}/2$. Five successive square roots suppress the sensitivity of $s_0$ to our crude estimate of $s_5$. Starting with $s_5\le\sqrt{4VtL_6/g_0^2}+b_5$, iterate
\[
 s_j^2\le (h_j+b_j)^2+
 \sqrt{L_{j+1}}(s_{j+1}+b_{j+1}+h_{j+1})
 +\tfrac32 L_{j+1}\sqrt{10t/(3g_0^2)} .
\]
The first term bounds the scalar contraction, averaging a column and its conjugate. Centering the fermion bilinear by half its trace leaves $[{\cal L}(A),{\cal L}(B)]={\cal L}([A,B])$ for gradients of entries and conjugate entries. The divergence drops from the real expectation by antisymmetry under conjugate transpose. With $[\partial_a,\partial_h]=\sum_b c_{ahb}\partial_b$ the bracket is
\[
 [\nabla f,\nabla g]^b=\sum_a[(\partial_a f)\partial_b\partial_a g-(\partial_a g)\partial_b\partial_a f]-\sum_{a,h}c_{ahb}(\partial_a f)(\partial_h g).
\]
For the Hessian terms put the singly differentiated orbital on the bra, using anticommutation to reverse one ordering. Its branch norms combine to at most $\sqrt{L_{j+1}}$. The ket has the commutator at the next order with divergence removed. Each of the two half-traces costs at most $\sqrt{L_{j+1}}h_{j+1}/2$ by Cauchy--Schwarz. For the last term contract two generator indices at the same link with norm $\sqrt5$ by the adjoint Casimir. Use the specified-link bound above and $\|\nabla\Omega_{\rm vac}\|^2=2Vt/g_0^2$, including the factor $3/2$ for centering.

At $j=0$ the electric zero-point energy accounts for much of $t$. Use the curl field $Y=Jp$ with coefficients $c_i$ of degrees $1,3,5$ given by $(.397714135659601,-.031672098543904,.002348642459749)/1.000000395869$. For $\nabla+Y/g_0^2$ the curl estimate replaces $t$ by $t'=t+m-55.917995+1.909028g_0^2m$. For a real gradient $A$ of a source entry, set $M=A\cdot Y$. Integration by parts gives
\[
 \|{\cal L}(A)\Omega_{\rm vac}\|^2
 =\|({\cal L}(A)+M/g_0^2)\Omega_{\rm vac}\|^2
 -\|M\Omega_{\rm vac}/g_0^2\|^2+g_0^{-2}\langle\partial_A M\rangle .
\]
Summing over real and imaginary parts, bound the last derivative average by $B_*=(\sqrt{12}+18.463\sqrt{2g_0^2m/3})L_1+\sqrt{L_1 R_1 g_0^2m/5}$. The curl norm bounds differentiation of $p$. In $J$ each internal plaquette joins prefixes differing by at most three links, and the final prefix has length at most three. Thus the number of differentiated transports weighted in absolute value is at most $\sum_{i=0}^2 4\cdot 9^i |c_{2i+1}|\,3(i+1)<18.463$. Each adjoint insertion costs at most the length of the link variation. Use the specified-link bound twice by Cauchy--Schwarz and average the terminal plaquette over translations and rotations. The last term bounds $\tfrac12\partial_Y |A|^2$ using $R_1$. Changing from right to left coordinates adds no term since $\langle A,[A,Y]\rangle=0$ in each link algebra. By the reverse triangle inequality replace $h_0+b_0$ by $(r_*+\sqrt{r_*^2+2B_*/g_0^2})/2$, where $r_*=b_0+\sqrt{R_0 t'/(5g_0^2)}$.

\lead{Interference with hopping}
The electric and hopping amplitudes can interfere because the hopping coefficients depend on the links. For the hopping column $D_{\rm L}$ the scalar contraction vanishes by the spin trace in its $\mathrm{LL}$ block. Passing derivatives through the coefficients leaves a traceless one-body matrix and its adjoint. For their Hermitian sum the positive eigenvalues sum to half the trace norm, bounding the second quantization in absolute value. Cauchy--Schwarz thus bounds the interference for the unnormalized packet by
\[
 g_0^2\|\nabla F_{\rm orb}\|\|\nabla(D_{\rm L}F_{\rm orb})\|
 \le g_0^2\sqrt{L_1}(5.903011\sqrt{L_1}+5.595547\sqrt{C_r}).
\]
The first coefficient is the spin-averaged bound above. For the second, at fixed output and path order sum absolute hopping coefficients times visits to a given link, then sum the squares over links, spin components and attachments. The packet row density is at most one by scalar domination. On a $256^3$ Fourier grid include windings in the visits. For the omitted tail and aliases weight each coefficient at maximum displacement $r\ge128$ by $\sqrt{3r(1+r/32)}+\sqrt{1536}$ and use Cauchy--Schwarz with the conservative allowance $\sum_{d,i}d_i^8\|D_{{\rm L},d}\|_F^2/2\le178837.802$. By Parseval this moment is obtained from the fourth axial derivatives of the column for one color, including all output attachments and their phases.

For $\overline{\mathbf5},\mathbf{10}$ the estimates give $g_0^4s_0^2\le.00634,.01021$ and interference at most $.005712,.008568$, respectively. Before normalization allow $\epsilon=.012106,.018860$ for the sums.

\lead{The spectral moment}
We now combine the three contributions to the frequency moment before dividing by the packet norm. This retains the correlation between the hopping estimate and the normalization of the smeared packet. Let $d\lambda$ be the normalized spectral measure of $\Delta_{\rm lat}$ in $K$, including the vacuum average, so that $\int x\,d\lambda\le c$. With the polynomial $q$ above and electric and mixed contribution at most $\epsilon$ before normalization, we have
\[
 m_2\le\frac{\int q(x)f(x)\,d\lambda+\epsilon/z}{\int f(x)\,d\lambda}.
\]
To obtain an upper bound $v$ on $m_2$ using only the support of $d\lambda$ and the bound $c$ on its mean, we introduce a positive slope $\xi$. For $\overline{\mathbf5}$ and $\mathbf{10}$ respectively use $(\epsilon,v,\xi)=(.012106,.08006,2.726441669),\  (.018860,.10167,2.861729407)$. With $q(x)$ rounded up to $.020314787+2.159010722x+24.437556402x^2$, we find
\[
 [v-q(x)]f(x)-\epsilon/z+\xi(x-c)\ge0 \qquad (0\le x\le6) .
\]
To check this, start with the full interval and bisect each piece having a negative coefficient in the degree-18 Bernstein basis. Using the printed decimals as rationals, ten bisections in depth suffice. On integration the last term is nonpositive, giving $m_2\le v$.

For a calibration of the matter contribution freeze the links at identity and omit electric dynamics. Weight each antiperiodic momentum $p$ by the squared Fourier envelope after smearing. The normalized means of
$\varepsilon(|p|)^2\cos^2\theta+(1+2\sum_i(1-\cos p_i))\sin^2\theta$ and $\sum_i(1-\cos p_i)^2$ give $m_2=.03107$ and $b=.01120$ after taking the square root for $b$. Here $\theta$ is the mixing angle in Eq.~\eqref{eq:pr-rotation}, continued by $\pi/2$.

\lead{The current beyond the sine hopping}
It remains to bound $p_j$ in Eq.~\eqref{eq:pw-static}. Subtract the sine hopping from the $\mathrm{LL}$ block. The remaining spin components are $B_i(p)=[\sin p_i-p_i\varepsilon(r)/r]h(r)$, with $r=|p|$ and $h=\cos^2\theta$. For $F_h(s)=(2\pi^2)^{-1}\int_0^{1.2}r^2 h(r)\operatorname{sinc}(rs)\,dr$, the Fourier coefficients satisfy
\[
 iB_{i,d}=\tfrac12[F_h(|d-\mathbf e_i|)-F_h(|d+\mathbf e_i|)]
          +\partial_{d_i}F_{h\varepsilon/r}(|d|).
\]
At a fixed output $x$ list the lines through it. For each displacement $d$ and each of the six orders of the hop from $x+d$, count every traversal of a link on one of these lines, including reversals and windings. Weight each occurrence by $|\cos[k\cdot(x_0-x)]|/l_j$ for its line. The Cartan sum costs at most the sum of squares already divided out, by Cauchy--Schwarz on the two sides of a unitary transport. Multiply by $|B_{i,d}|$, average over orders and the indicated line choices, sum over displacements and take the Euclidean norm of the three spin sums. For fixed displacement the same bound holds at every output, and the accompanying translation is unitary. Summing in norm therefore bounds the operator on the normalized orbital. Spin orthogonality gives the Euclidean norm and hence the estimate of $p_j$.

We use $|d|_\infty\le64$ and split the radial integral at $.5$. Increasing the Gauss order from 160 to 224 per interval changes the estimates by less than $10^{-9}$. For each axis $l$ and component $i$ the sum of $|d_l B_{i,d}|$ over $64<|d|_\infty\le192$ is below $.000844$. For the remaining tail take $D_6=\|(\nabla_p^2)^3 B\|_2$ in normalized momentum measure, summing the three components in quadrature. Differentiating the radial functions to sixth order and using 24 angular nodes in $p_i/r$ gives about $28\,363$ at both radial orders. Allow $37\,000$. By Parseval, cubic symmetry and Cauchy--Schwarz,
\[
 \sum_{|d|_\infty>192}|d_l B_{i,d}|
 \le\frac{D_6}{3}\left(\sum_{|d|_\infty>192}|d|^{-10}\right)^{1/2}<.000171 .
\]
Here we used the volume integral outside radius $192.5$ and a factor $(1+\sqrt3/386)^{10}$ for replacing points by unit cubes. Allowing $.0013$ per axis in the word divided by $l_j$ in each spin sum gives $.07385$ and $.07733$, rounded up to $.075$ and $.079$ in Sec.~\ref{sec:prwave-current}.

\SupplementSection{Scattering and recoil in the singlet sector}{sec:prrecoil}

To see the gauge field react to the fermions, we inject a singlet pair and measure the change in its energy. Uniform modes can absorb energies well below the first propagating gluon's energy $2\sin(\pi/n)$. We first estimate the energy transferred to the uniform modes alone. We then compare moving and frozen uniform modes, allowing radiation in both and tagging the pair by its momenta. Finally we test handedness by interference between three directions of recoil.

\subsection{An energy measurement on the pair}\label{sec:prrecoil-energy}

To forbid annihilation into gluons we choose a light fermion and antifermion of different generations at momenta $\pm p$. Take $n=32$, $g_0=0.01$, $a=1$ and $p=(1,1,1)\pi/32$ on the first antiperiodic shell. At identity links $2E_p=2\varepsilon(|p|)\simeq0.3393$.

With $u_\pm$ the normalized spinors of energies $\pm E_p$, a source in the common color frame of Sec.~\ref{sec:prwave-detector} is
\begin{equation}
 \sum_c \mathrm L_{1,r}^\dagger(p,c)\,u_+u_-^\dagger\,\mathrm L_{2,r}(p,c),
 \label{eq:prec-source}
\end{equation}
where $c$ runs over the colors of $r=\overline{\mathbf5}$ or $\mathbf{10}$. Removing a negative-energy fermion at $p$ creates the antiparticle at $-p$. A spin-independent density would give zero since $u_+^\dagger u_-=0$. We assume source and detector matched to the light bands in the same frame. Both fermion modes have label $p$, so the two changes in occupation cancel in the species sum of Sec.~\ref{sec:prwave-detector}. We resolve the generations and bands separately.

At measured uniform field $Z$ [Eq.~\eqref{eq:pw-soft}], resolve the instantaneous pair energy. Its spectral projectors transform covariantly, making the energy distribution invariant under common color rotations. Subtract $2E_p$ and the constant shifts specified below. The loss $\Delta E$ is the mean reading at zero delay minus that after time $t$, measured on independent samples.

First hold both momenta fixed and omit radiation. At frozen $Z$ the measured matrix then generates evolution up to a constant. Even a mixture of frozen fields gives zero loss.

\subsection{Quantum motion of the uniform links}\label{sec:prrecoil-motion}

We first allow energy transfer only to the 72 uniform coordinates in the well $|Z|<8$. Let $D_{\rm g}$ denote $H_{\rm soft}$ of Eq.~\eqref{eq:pw-soft} above its vacuum energy in units of $s=g_0^{2/3}/n\simeq0.00145$. The wave function $M(Z)$ transforms by color conjugation in $r$. With color inner product $\operatorname{tr}_r(M^\dagger M')/\dim r$ the initial singlet is $\psi=\Omega I$ for normalized gauge vacuum $\Omega$. Put $Z_\parallel=\sum_i p_i Z_i/|p|$ and $Z_r=T_r(Z_\parallel)$. To first order in $sZ$ the centered pair energy in soft units is
\begin{equation}
 VM=v\{Z_r,M\},\qquad v=\varepsilon'(|p|)\simeq0.993 .
 \label{eq:prec-v}
\end{equation}
The hole subtracts a negative energy, giving the plus sign on the right action. Thus $V\psi=2v Z_r\Omega$ carries color in the pair and compensating color in the gauge field.

By energy conservation under $D_{\rm g}+V$, $\Delta E/s$ equals the increase in $\langle D_{\rm g}\rangle$. This includes the change in sea energy through the fermion contribution $+0.01187$ to $\lambda$. For matrix polynomials $F,G$ the vacuum equation and integration by parts give
\begin{equation}
 \langle\Omega F|D_{\rm g}|\Omega G\rangle
   =\tfrac12\langle\nabla F^\dagger\cdot\nabla G\rangle_\Omega .
 \label{eq:prec-gradient}
\end{equation}
Here $\langle\cdot\rangle_\Omega$ averages with $|\Omega|^2$ and the normalized trace. Applying Eq.~\eqref{eq:prec-gradient} to $2vZ_r$ gives $\Delta E/s=2v^2 C_r\tau^2+o(\tau^2)$ before filtering, with $\tau=st$ and quadratic Casimir $C_r=12/5$ or $18/5$ for $\overline{\mathbf5}$ or $\mathbf{10}$.

\lead{Three states}
To estimate the loss at finite time we keep the states reached by applying $V$ up to twice. This gives the trial space spanned by $I,Z_r,Z_r^2-m_2 I$ times $\Omega$, with $m_j=\langle Z_r^j\rangle_\Omega$. These are orthogonal by inversion symmetry and the subtraction. Set $b=m_4-m_2^2$. After normalization $D_{\rm g}+V$ projects to
\begin{equation}
 \begin{pmatrix}
 0&2v\sqrt{m_2}&0\\
 2v\sqrt{m_2}& C_r/(2m_2)&2v\sqrt{b/m_2}\\
 0&2v\sqrt{b/m_2}&(2C_r-5/2)m_2/b
 \end{pmatrix}.
 \label{eq:prec-three}
\end{equation}
The last entry follows from $\sum_\alpha T_r^\alpha Z_r T_r^\alpha=(C_r-5/2)Z_r$. Only $V$ contributes off diagonal. Starting in the first state, exponentiate this matrix for time $\tau$ and take minus the final expectation of its off-diagonal part to obtain $\Delta E/s$.

Only two equal-time moments enter. For Euclidean step $h_t$ in soft units use the action $\sum_{\rm slices}(|\Delta Z|^2/(2h_t)+h_t V_4)$ with a common Haar color twist relating the endpoints to project onto singlets. We use hybrid Monte Carlo for the paths and Metropolis updates for the twist. Reweight each path by $\exp[-h_t\lambda\sum_{\rm slices}|Z|^2]$ inside the well and by zero if any slice leaves it.

To sample long paths efficiently, use Gaussian coordinates for a twisted oscillator of frequency $1.7$. At slice $j$ take $[Z(j)-\rho Z(j-1)]/\sqrt{h_t\rho}$ with $\rho=\exp[-2\operatorname{arsinh}(1.7h_t/2)]$, imposing the twist across the endpoint. Subtract the oscillator potential from $V_4$ in the interaction. Propose an independent Haar twist at fixed Gaussian coordinates, including the Jacobian of the map back to the path in the acceptance ratio. Then evolve the Gaussian coordinates with fresh Gaussian momenta for a trajectory length uniform on $[1.15,2.15]$, using equal steps of at most $0.20$. Each step consists of a half kick from the interaction, exact unit-frequency evolution in the Gaussian coordinates and a second half kick.

At inverse temperature 9 and $h_t=1/16$ we measure the first slice on each of 64 paths per chain after 32 warmup updates. Normalize weights within each of 12 independent chains. Averaging the chains equally gives $(m_2,m_4)=(0.776(10),1.188(38))$ and $(1.163(15),3.155(82))$ for $\overline{\mathbf5}$ and $\mathbf{10}$, respectively. Before rounding the second moments are in the exact ratio of the Casimirs. Parentheses indicate sampling errors across chains. At $t=200$ we find losses $0.374s$ and $0.558s$. Repeating the calculation with 16 chains at inverse temperature 6 and $h_t=1/8$ changes each loss by less than $0.3\%$.

\lead{Dependence on the basis}
To allow transverse excitations in the $\overline{\mathbf5}$, form matrix products of the three $T_r(Z_i)$ times traces of such products, through total degree four. The linear uniform-mode Hamiltonian $D_{\rm g}+V$ and the initial state $\psi$ have the continuous $\mathrm O(2)$ symmetry of rotations and reflections fixing $p$. Average over this group and impose the further symmetry $F(Z^T)^T=F(Z)$. The spaces through degrees two, three and four have dimensions 6, 14 and 42. Use the vacuum averages of $F^\dagger G$, $F^\dagger(VG)$ and Eq.~\eqref{eq:prec-gradient} to solve the generalized eigenvalue problem. For the gradient contraction differentiate both factors along the same random direction. At each sample draw its three color vectors independently and uniformly on the sphere of radius $\sqrt{24}$, giving unit covariance.

For this check, filter $\psi$ in energy $E=2E_p+s(D_{\rm g}+V)$ and normalize the result. Use unit amplitude through $0.408$, $\cos^2[\pi(E-0.408)/0.024]$ up to $0.42$ and zero thereafter. At inverse temperature 16 and $h_t=1/16$ we pool weights over 12 chains of 48 paths after 200 warmup updates, sampling eight equally spaced slices per path. The chains accepted $95\%$ of path proposals and $49\%$ of twists. We average the matrix elements over $Z$ and $-Z$ and estimate sampling errors by leaving out one chain at a time in a jackknife.

For the loss at $t=200$, degrees two, three and four give $0.37357(22)s$, $0.37315(11)s$ and $0.37311(11)s$. This stability tests the truncation within the linear approximation. At degree four, doubling $h_t$ at inverse temperature 16 gives $0.37293(23)s$ in eight chains. At the original step, reducing the inverse temperature to 12 gives $0.37288(13)s$ in ten chains. Both checks use 100 warmup updates and 48 paths per chain. The quoted errors describe sampling only.

\lead{Color correlations}
Independent oscillators can absorb energy too. The Yang--Mills interaction favors commuting fields, so we test for color correlations by weighting each centered energy reading by
\begin{equation}
 w=1-\frac{\sum_{j=1}^2 |i[x,y_j]|^2}
                {(5/24)|x|^2\sum_{j=1}^2|y_j|^2},
 \qquad |x|^2=2\operatorname{tr}_{\mathbf5}x^2 ,
 \label{eq:prec-color}
\end{equation}
where $x=Z_\parallel$ and $y_1,y_2$ are the transverse fields in the fundamental. Set $w=0$ for vanishing denominator. The denominator is the mean numerator under a relative Haar rotation since the adjoint has Casimir 5 and dimension 24.

For independent isotropic harmonic oscillators in their vacuum, Eq.~\eqref{eq:prec-v} leaves the transverse modes unexcited even with filtering. Averaging $w$ at fixed $x$ then gives zero. For Eq.~\eqref{eq:pw-soft}, measuring $wV$ in the degree-four calculation gives a weighted loss $0.0884(15)s$ at $t=256$ and about $0.093s$ at inverse temperature 12. The weight is sensitive even to correlations already present in the vacuum. The oscillator comparison assumes linear coupling, since band curvature can itself excite transverse modes.

\subsection{Separating recoil from radiation}\label{sec:prrecoil-radiation}

Gluon emission can imitate recoil even at frozen $Z$. To separate the two effects we compare a lower estimate of the loss with moving uniform modes to an upper estimate with frozen modes. We assume mirror separation and a matched vacuum and detector. Take $r=\overline{\mathbf5}$ and $t=200$ ($\tau=0.2901$). We first allow for curvature of the fermion bands, then include up to one propagating gluon in both estimates.

Start with $\psi=\Omega I$ for moving fields or the same color singlet at each fixed $Z$ for frozen fields, with no propagating gluon above the matched vacuum. Filter with the evolution Hamiltonian, subtracting the common self-energy $\delta E\simeq-1.03915\times10^{-5}$ from its excitation energy. At the resulting energy $E$ transmit amplitude $f(E)=\Pr(0.408+\sum_{i=1}^4 x_i>E)$ with independent $x_i$ uniform on $[0,0.033]$. This broader filter tapers to zero by $0.54$.

At momentum label $p$ require a particle in the positive band of generation 1 and a hole in the negative band of generation 2, summing over colors. The hole carries physical momentum $-p$. The two tagged momenta sum to zero, and the flat-link vertices used here conserve lattice momentum. A single gluon would therefore have to carry zero momentum. Two gluons could have opposite momenta.

From the instantaneous pair energy plus $\delta E$ subtract $2E_p+\delta E+s\chi$, with $\chi$ the curvature shift below. Average per supplied singlet, recording zero if the energy filter or either momentum tag fails. Perform the subtraction only on accepted events. At both zero delay and time $t$ we therefore use the transmitted state without renormalization.

\lead{Curvature and motion of the spinors}
A linearized energy reading can change in a static field if the dispersion is nonlinear. We therefore use the same instantaneous bands for evolution and detection. To sum the paths of Sec.~\ref{sec:practical}, diagonalize each $T_r(Z_i)$ separately. For each triple of eigenvalues $\zeta_i$ multiply $H_{\mathrm L}(p+s\zeta)$ by the three color projectors in path order. Sum over triples and average the six orders. All arguments remain in the pure $\mathrm L$ region. Use the polar part of the projection from each free spin subspace onto its instantaneous band as the band isometry $W$. Act on $M$ with the positive band on the left and subtract the negative band on the right.

Call the centered result $V+B$ in soft units. The curvature shift subtracted in these units is $\chi=s C_r(23/72)[\varepsilon''(|p|)+2v/|p|]\simeq0.0129$, using $|Z|^2\simeq23$ on average in the quadratic term.

Following the spinors adiabatically changes the electric energy by $C$. Replace $\nabla$ by $\nabla+A$ with connection $W^\dagger\nabla W$ on each leg, dualized on the hole. A derivative of the filled sea can promote a negative-energy fermion to the positive band. The extra particle blocks a final state in generation 1 and the hole removes an initial state in generation 2. Subtract half the squared off-band derivatives for these two transitions from the scalar potential. Before including radiation, the pair loss equals the gain in $\langle D_{\rm g}+C\rangle$.

\lead{A lower estimate for the energy transfer}
To estimate the gain without a polynomial truncation, we look for the component along $V\psi$ in the energy inner product. We first use the linear coupling, then allow for $B$, $C$ and the filter. Writing $\langle D_{\rm g}\rangle_\phi=\langle\phi|D_{\rm g}|\phi\rangle$ without renormalization, we have by Cauchy--Schwarz
\begin{equation}
 \sqrt{\langle D_{\rm g}\rangle_\phi}
 \ \ge\ \frac{|\langle D_{\rm g} V\psi|\phi\rangle|}{\sqrt{\kappa}},
 \qquad \kappa=\langle V\psi|D_{\rm g}|V\psi\rangle=2v^2C_r .
 \label{eq:prec-overlap}
\end{equation}
First take $\phi=e^{-i\tau(D_{\rm g}+V)}\psi$. Let $\omega,\sigma^2$ be the mean and variance of $D_{\rm g}$ in $V\psi/\|V\psi\|$. By inversion symmetry $Q^2=\|(D_{\rm g}+V)^2\psi\|^2=\kappa(\omega+\sigma^2/\omega)+\langle V^4\rangle_\psi$. Split $D_{\rm g}V\psi$ into $\omega V\psi$ and an orthogonal remainder. With $x=\tau(D_{\rm g}+V)$, $\cos x$ preserves Hermitian color matrices and contributes only to the real part. For the sine use $x\sin x\ge x^2-x^4/6$ on the first component and $|\sin x-x|\le x^2/\pi$ on the remainder, orthogonal to $x\psi$. This gives a lower estimate for $\sqrt{\langle D_{\rm g}\rangle_\phi}$
\begin{equation}
 \tau\sqrt\kappa-\frac{\tau^3\omega Q^2}{6\sqrt\kappa}
        -\frac{\tau^2 Q}{\pi}\sqrt{\frac{\sigma^2}{\omega}} .
 \label{eq:prec-lower}
\end{equation}

As in Sec.~\ref{sec:prwave-soft}, $\omega=36/R^2$ and $\sigma^2=2K/R^2-\omega^2$. We estimate the vacuum means $R^2$ of $|Z|^2$ and $K$ of $-\Delta_Z/2$ variationally. Starting from 1 take all sequences of Cartesian Laplacians and at most three multiplications by $V_4$. Restrict to the unit sphere, append $V_4^4,V_4^5$ there and orthogonalize by increasing degree. This leaves 14 independent angular functions of degrees $0,4,4,4,6,6,6,8,8,8,10,12,16,20$. For the last two orthogonalized powers retain the full angular kinetic matrix. Angular averages follow by Wick contraction of a standard Gaussian divided by the corresponding radial moment. For degree $d$ use radial factors
\begin{equation}
 [1-(|Z|/8)^{32}]e^{-y/2} y^{d/2} L_j^{35+d}(y),
 \qquad y=|Z|^2/0.62,\quad j=0,\ldots,7 ,
\end{equation}
with generalized Laguerre polynomials $L_j^\alpha$. The lowest variational state gives $R^2\simeq22.87$, $K\simeq29.70$ and $\sigma^2\simeq0.12$.

We test sensitivity to the approximate vacuum by allowing $21.68\le R^2\le24.32$ and $\sigma^2\le0.283$. Averaging over opposite beams in the ensemble at inverse temperature 9 gives $\langle V^4\rangle_\psi=18.5(6)$, $\|B\psi\|=0.00880(11)$ and $\|BV\psi\|=0.0153(2)$. Taking 25, 0.012 and 0.020 as upper limits on these three quantities, respectively, gives $Q\le5.811$ and a lower estimate of 0.458 in Eq.~\eqref{eq:prec-lower}. The estimates below assume these ranges.

A state error of norm $e$ changes the right side of Eq.~\eqref{eq:prec-overlap} by at most $1.361e$, since $\|D_{\rm g}V\psi\|/\sqrt\kappa=\sqrt{\omega+\sigma^2/\omega}$. Expanding the linear evolution to first order inside the integral for the change due to $B$ bounds the state error by
$\tau\|B\psi\|+\tau^2\|BV\psi\|/2+\tau^3 Q\sup\|B\|/6\le0.0117$.
We derive below $\sup\|B\|\le0.3102$ and $\|C\phi\|\le0.000834\|\nabla\phi\|+0.000294\|\phi\|$. With $\|V+B\|\le16v\sqrt{0.4}+0.3102<10.357$, energy conservation gives $\|\nabla\phi\|\le10.92$ (vacuum energy below 47.18, potential above $-1.48$, initial energy below 0.03). Integrating the bound on $\|C\phi\|$ over time $\tau$ adds at most $0.00273$ in state norm.

Let $P$ project onto energies of $H'=D_{\rm g}+C+V+B$ above $u_0=(0.408-2E_p)/s-\chi\simeq47.37$. Since $H'\psi=V\psi+(B+C)\psi$,
\begin{equation}
 u_0\|P\psi\|\le\|PH'\psi\|\le\|(B+C)\psi\|+\|H'V\psi\|/u_0<0.1449 .
\end{equation}
Here $\|H'V\psi\|\le Q+\|BV\psi\|+\|CV\psi\|$ and $\|\nabla(V\psi)\|^2\le2(\kappa+48.66\kappa/\omega)$. The filter changes the state by at most $\epsilon=0.00306$ in norm and fails with probability below $10^{-5}$. In the filtered input $\langle D_{\rm g}+C\rangle$ is at most $0.000273+2\epsilon\|C\psi\|+\epsilon(0.1449+10.357\epsilon)<0.00088$, expanding about $\psi$ whose first-order connection term vanishes. In the final state use Eq.~\eqref{eq:prec-gradient} with $\nabla+A$ and the triangle inequality. Including the scalar term gives a lower estimate before radiation,
\begin{equation}
 \Delta E/s\ \gtrsim\ [0.458-1.361(0.0117+0.00273+\epsilon)-0.000834/\sqrt2]^2-0.000273-0.00088\simeq0.187 .
\end{equation}

\lead{Estimating the band corrections}
The small band corrections follow from weak spin mixing. In the free spin basis the instantaneous Hamiltonian has diagonal blocks $\pm(E_p+K_p)$ and upper off-diagonal block $L_p$. Write the positive band as the graph of a color matrix $F$, so that
\begin{equation}
 W=\binom{I}{F}(I+F^\dagger F)^{-1/2},\qquad
 \{E_p+K_p,F\}=L_p^\dagger-F L_p F .
\end{equation}
For norm bounds $k,l$ on $K_p,L_p$ this gives $\|F\|\le\xi$, the smaller solution of $2(E_p-k)\xi=l(1+\xi^2)$, by continuity from $Z=0$.

Let $b_0=8s\sqrt{0.4}$ bound the link shift and $G$ be the integral of Eq.~\eqref{eq:pr-light} with exponent reversed. Put $J_*=\sqrt3 G''(|p|+b_0)$. In Cartesian powers of the momenta, $G$ majorizes the absolute radial coefficients and $\sqrt3$ bounds the spin sum by Cauchy--Schwarz. Thus the nonlinear remainder for each ordering is at most $h=J_* b_0^2/2$. Take
\begin{equation}
 k=v b_0+h,\qquad l=8s\sqrt{0.5}\, E_p/|p|+h .
\end{equation}
For unit color vectors, tracelessness bounds the real longitudinal generator by $\sqrt{0.4}$ and the Frobenius norm bounds the complex transverse one by $\sqrt{0.5}$. With $S=(I+F^\dagger F)^{1/2}$ the band energy $S(E_p+K_p+L_p F)S^{-1}$ differs from $E_p+K_p$ by at most $\sqrt{1+\xi^2}\,l\xi+k\xi^2$. Add $h$, count both legs, divide by $s$ and add $\chi$ to bound $\|B\|$.

For first derivatives take the root sum of squared norms, for diagonal second derivatives the sum of norms. Put $b_1=s(\sum_\alpha\|T_r^\alpha\|^2)^{1/2}$ in the generalized Gell-Mann basis. Differentiate the scalar equation for $\xi$ twice using
\begin{equation}
 k'=v b_1+\sqrt3 J_* b_0 b_1,\qquad
 l'=\sqrt2 b_1 E_p/|p|+\sqrt3 J_* b_0 b_1,\qquad
 k''=l''=3J_* b_1^2 .
\end{equation}
This majorizes the differentiated matrix equation, giving $(\xi,\xi',\xi'')\simeq(0.02524,0.01651,0.000802)$. For both legs the anti-Hermitian part of $S^{-1}F^\dagger(\nabla F)S^{-1}+(S-I)\nabla S^{-1}$ gives $\|A\|\le2\xi\xi'(1+\xi^2/2)$ and $\|\nabla\cdot A\|<0.000042$ using $\|(S^{-1})''\|\le(1+3\xi^2)(\xi')^2+\xi\xi''$. The blocked transitions contribute at most $(\xi')^2$ to the scalar potential.

\lead{One propagating gluon}
At identity links the lowest energy of this pair plus a propagating gluon, $2E_p+2\sin(\pi/n)\simeq0.5353$, lies inside the taper. Include emission and absorption on either leg at every nonzero gluon momentum and both transverse polarizations. For transition $j$ let $w_j$ be the gluon frequency, $e_j$ the recoiling fermion energy and $J_j$ the polarized current matrix element with color removed. In first-order perturbation theory the color-summed weight of this component in the dressed pair is
\begin{equation}
 z_j=\frac{g_0^2 C_r |J_j|^2}
 {2n^3 w_j\,[e_j+w_j-E_p]^2}.
 \label{eq:prec-rad}
\end{equation}
Use Eq.~\eqref{eq:pw-current} at identity links with the full column of $D$ in Eq.~\eqref{eq:pr-h} on $\mathrm L$. The other term acts only on primed fields. Project onto the massive Dirac bands and the charged $\mathrm C$ bands with primed momentum $|q|<4$ of Sec.~\ref{sec:practical-flat}. Only states of the incident energy sign contribute to emission. To bound the unresolved weight, however, subtract both signs of every resolved band from the squared current norm. By the equal-time anticommutator the remainder bounds the missing strength. Assign it all to threshold $\Lambda$ for an upper estimate. Sum over both legs for one input direction. Each emitted state has at most two incident directions since either spectator fixes both momenta. Thus $z=2\sum_j z_j<3.452\times10^{-5}$ bounds the squared dressing norm for coherent input on the eight directions.

To find $\delta E$ subtract the shift of $u_-$ from that of $u_+$. For an orbital $u$ of energy $E=\pm E_p$ the order-$g_0^2$ shift in Feynman gauge is
\begin{equation}
 \frac{g_0^2 C_r}{2n^3}\sum_{q\ne0}\frac1w\left[
 \sum_b\frac{|\mathbf j_b|^2-|\rho_b|^2}{E-\eta_b(e_b+w)}
 +\frac12\sum_i\frac{u^\dagger[D(p+q_i \mathbf e_i)+D(p-q_i \mathbf e_i)-2D(p)]u}{\widehat q_i^2}\right].
\end{equation}
Here $q$ runs over nonzero gauge momenta, $w=|\widehat q|$, $b$ labels states of signed energy $\eta_b e_b$ ($\eta_b=\pm1$) at $p+q$, and $\mathbf j_b,\rho_b$ are the full spatial current and density from $u$ to $b$, without color factors. For zero $q_i$ use a second derivative along axis $\mathbf e_i$. Allowing either sign at $\Lambda$ for the unresolved weight changes $\delta E$ by less than $10^{-9}$.

The two legs can also exchange momentum elastically. For $p\to q\ne p$ take density and transverse current matrix elements $\rho_i,\mathbf j_i$ on each leg $i$, reversing the spinors on the hole leg. In a color channel of pair Casimir $C_{\rm pair}$ the exchange is
\begin{equation}
 \left(\tfrac12 C_{\rm pair}-C_r\right)
 \frac{g_0^2(\rho_1\rho_2-\mathbf j_1\cdot\mathbf j_2)}
 {n^3|\widehat{q-p}|^2} .
 \label{eq:prec-exchange}
\end{equation}
Set the diagonal to zero, reserving zero momentum transfer for the uniform modes. Diagonalization on the eight directions with $C_{\rm pair}=0,5$ gives norm below $5.68\times10^{-7}$.

\lead{Virtual corrections}
Radiation affects the reading even when the gluon is reabsorbed before detection. We include this virtual process by dressing the pairs, then bound the error in treating the dressed space as invariant. If $T_j$ is the emission map into channel $j$, put $Y_j=-T_j/(e_j+w_j-E_p)$. Write $T=(T_j)_j$, $Y=(Y_j)_j$. The polar isometry $J$ of $J_0=\binom{I}{Y}$ embeds the eight pairs with their gluon clouds. Add $\delta E$ and the elastic matrix to the pair block, subtracting $T^\dagger Y$ to avoid counting virtual exchange twice.

First place the spinor correction $C$ in the dressed subspace. In soft units let $d$ bound the change from the pair Hamiltonian within this subspace and $c$ the coupling out of it. The amplitude to leave is at most $c\tau$. In the return amplitude a second transition is needed, so integration over the two ordered times gives a total error of at most $d\tau+c^2\tau^2/2$.

The filter also involves time evolution, so the same estimates enter the preparation. When comparing the filters we subtract the two propagators before integrating, so the constant at $u=0$ cancels. Here $u$ is Fourier time conjugate to energy in soft units. The convolution in $-f'$ gives $|u\widehat f(u)|=\operatorname{sinc}^4(0.033u/(2s))$, with $\operatorname{sinc} x=\sin x/x$. Its integral against $du/(2\pi)$ is $x_f=8s/(3\times0.132)$ and with an extra $|u|$ is $y_f=64s^2\log2/(\pi\times0.132^2)$.

Thus within the dressed subspace the filter differs from the pair filter by at most $d x_f+c^2 y_f/2$. The amplitude to leave this subspace during filtering is at most $c x_f$, and returning during evolution costs another factor $c\tau$. Let $\delta_C$ bound the error per unit time in moving $C$ to the ordinary pair. This adds at most $\delta_C(\tau+x_f)$ for evolution and filtering together. Using $\|f\|_\infty\le1$ and projecting onto ordinary pairs at both ends, we bound the error in the filtered return amplitude by
\begin{equation}
 \eta(\tau)=(d+\delta_C)(\tau+x_f)+\tfrac12 c^2(\tau^2+2\tau x_f+y_f)
   +2z+2\sqrt{z}\,c(\tau+x_f).
 \label{eq:prec-eta}
\end{equation}
The last terms allow at each end an amplitude $\sqrt z$ orthogonal to the dressed space and a normalization change $z/2$ within it.

To estimate $c$ and $d$, first omit $C$. In soft units let $H_0$ be the pair Hamiltonian including $\delta E$ but no exchange, and $H_1$ the enlarged Hamiltonian. The radiation component of $H_1J_0-J_0H_0$ receives no contribution from the common $D_{\rm g}$ or spectator. The hard detunings cancel $T$ by the choice of $Y$. Couple each outgoing particle linearly to $Z$ through its color and group velocity. Color conservation leaves only differences of outgoing fermion and gluon velocities $v_j,v_g$ from the incident $v_{\rm in}$. Allowing $0.02$ for $|\delta E|/s$ gives the multiplier
\begin{equation}
 a_j=8(\sqrt{0.6}|v_j-v_{\rm in}|+|v_g-v_{\rm in}|)+0.02 .
\end{equation}
Here $\sqrt{0.6}$ suffices for either fermion representation and 1 for the adjoint. For unresolved states we assume shifts up to $0.1$ in lattice units and use $a_j=82.02$. The radiation component then has norm at most
\begin{equation}
 c_0=\sqrt{2\sum_j z_j a_j^2}+\sqrt z(0.3102+0.05+1)\simeq0.101 ,
\end{equation}
where the additions cover $B$, $\chi$ and an allowance of one further soft unit for shifts in outgoing energies. The pair component has norm below $u_{\rm el}=5.69\times10^{-7}/s$ including rounding. Hence $c=\sqrt{c_0^2+u_{\rm el}^2}$ and $d=u_{\rm el}+\sqrt z\,c_0$ suffice. Write $J_0=JL$ with $L\ge I$. Projecting the residual perpendicular to $J$ and multiplying by $L^{-1}$ gives the bound $c$. Projecting with $J^\dagger$ and adding the adjoint gives $\|\{L,J^\dagger H_1J-H_0\}\|\le2d$, hence the bound $d$ since $L\ge I$.

For the two placements of $C$ use $\delta_C=2\sqrt z(16\times0.000834+0.000294)$ since $J$ differs from the ordinary inclusion by at most $\sqrt z$ and commutes with derivatives. A gradient bound of 16 suffices. Completing squares against half the positive detunings costs at most $4\sum_j z_j(e_j+w_j-E_p)/s<0.12$. Even after the allowed shifts this leaves a lower bound $-0.45\Delta_Z-70$ on the centered Hamiltonian. The input energy is below 15 and filtering attenuates only higher energies. Thus the squared gradient norm stays below $(70+15)/0.45<16^2$ during either evolution.

With readout norm bounded by $N=10.357$, the allowance on $\Delta E/s$ is $2N[\eta(\tau)+\eta(0)]\simeq0.031$. For frozen $Z$ omit the gauge kinetic term and allow another $2N\tau\times0.000294$ for residual static terms. At $t=200$ we estimate at least $0.156s$ for moving fields and at most $0.033s$ for any frozen mixture in this well. The frozen estimate is less than a quarter of the moving estimate at this delay. Their ratio varies with time (Fig.~\ref{fig:recoil}). The mean loss now reflects radiation and the probability of passing the tags as well as energy transfer to the uniform modes.

\begin{figure}[ht]
\centering
\includegraphics[width=3.43in]{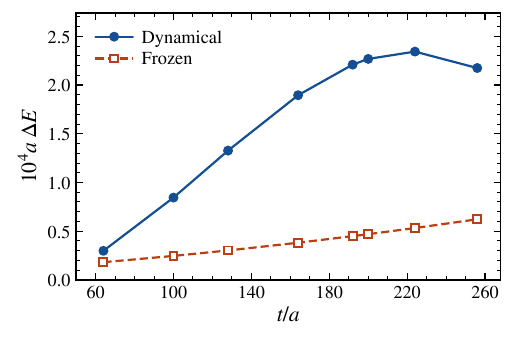}
\caption{Mean decrease in the centered energy of a $\overline{\mathbf5}$--$\mathbf5$ pair per supplied singlet on $32^3$. Failed filters and momentum tags count as zero. The circles give a lower estimate with moving uniform modes and the squares an upper estimate with frozen modes. Both calculations allow one propagating gluon.}
\label{fig:recoil}
\end{figure}

\lead{Higher pair momenta}
Exchange can spoil the momentum tag even without radiation in the final state. Include Coulomb exchange and absorption on the opposite leg into all 32\,760 higher momentum configurations $(k,-k)$. For each first-shell $p$ put $w=|\widehat{k-p}|$ and let $A_\pm$ be the norms of the transverse current columns from $u_\pm(p)$ to $k$ over polarizations and orbitals before band projection. The additional residual of $J_0$ has norm at most
\begin{equation}
 \frac{g_0^2 C_r}{sn^3}
 \left[\sum_{p,k}\frac{(1+A_+A_-)^2}{w^4}\right]^{1/2}<0.004 .
\end{equation}
Density columns have unit norm and both emission orders have detuning at least $w$. By orthogonality add $0.004^2$ to $c^2$, leaving $d$ unchanged. The loss allowance increases by less than $0.000025s$.

Higher pairs start at $0.6455$ before coupling to $Z$. Use the same kinetic term and velocity couplings. Since spectators $k$ distinguish final states, the squared coupling to retained radiation is at most
$[g_0^2 C_r/(2s^2 n^3)]\max_k\sum_p(A_+^2+A_-^2)/w<0.411^2$.
Together with Coulomb transitions from the first shell ($<0.002$), this costs less than $0.42$ in the gradient estimate.

\lead{Calibration with frozen fields}
At frozen $Z$ the dressed pairs lie well below the states with a propagating gluon. We can therefore sharpen the comparison by applying energy conservation within the low-energy subspace. The block orthogonal to the range of $J$ lies at least 80 soft units above the dressed block. A normalized state in this orthogonal complement has bare first-shell weight at most $z$. Radiation detunings exceed 135 before shifts of at most $8(1+2\sqrt{0.6})+2$ near threshold. Completing squares as above with $2\%$ of the detunings costs less than 3.

Including static terms gives coupling bound $c_f=c+0.000294<0.102$. As for $W$, the invariant low subspace has graph slope bounded by the smaller root $r_*$ of $80r_*=c_f(1+r_*^2)$. In its polar frame the generator differs from the block diagonal matrix of the eight directional readings by a constant and a term bounded, as for $J$, by $e_*=d+0.000294+c_f r_*\sqrt{1+r_*^2}$. Hence
\begin{equation}
 \Delta E/s\le 2e_*+N e_*^2[x_f^2+(\tau+x_f)^2]
    +8N(\sqrt z+r_*)^2<0.0071 .
\end{equation}
The first term allows for the difference from conserved energy at each delay. The amplitude to change direction is at most $e_* x_f$ after filtering and $e_*(\tau+x_f)$ after evolution. Squaring bounds the probability of failing the momentum tag at each delay, giving the second term. For the last term use the endpoint estimate in Eq.~\eqref{eq:prec-eta}. The two successive projections cost at most $\sqrt z+r_*$ in amplitude outside the invariant subspace and $z/2+\sqrt z\,r_*+r_*^2/2$ within it.

With higher pairs included the moving estimate still exceeds $0.155s$. To test sensitivity, hold the input and detector fixed and perturb each Hamiltonian by an operator of norm at most $hs$. The filter integral bounds the change in either loss by $2Nhs(\tau+2x_f)$, including refiltering at both delays. At $t=200$ a trial value $h=0.003$ gives less than $0.022s$ in each calculation. With the sharper frozen estimate the factor of four would survive since $0.155-0.022>4(0.0071+0.022)$.

We can separately check the free spinors in Eq.~\eqref{eq:prec-source}. For filled instantaneous negative bands Pauli blocking projects each spinor onto the desired band. The two overlaps act on opposite sides of the color matrix, each with spectrum in $[(1+\xi^2)^{-1/2},1]$ in the polar frames. Dividing the source by $\sqrt{\dim r}$ gives unit norm on the free sea. On the instantaneous sea the resulting vector has norm at most one and lies within $b_*=[1-(1+\xi^2)^{-1}]/2<0.00032$ of $(1-b_*)\psi$. The filter is contractive, leaving a moving estimate above $[0.155(1-b_*)^2-4Nb_*]s>0.141s$. Normalizing the supplied singlet before filtering can only increase this positive lower estimate. The frozen estimate holds for any such input at fixed $Z$.

The total error in matching to the microscopic theory is unknown. In particular we have no bound of the size used in the sensitivity test on the combined effects of further radiation, field dependence of the emission vertices and derivatives of the outgoing spinors.

\subsection{A transverse exchange amplitude}\label{sec:prrecoil-collision}

The linear coupling in Eq.~\eqref{eq:prec-v} depends on the dispersion and color charge alone. To isolate the spin dependence of elastic exchange, backscatter a particle from $p$ to $-p$ in coincidence with the recoil of an antiparticle of another generation. The incoming and outgoing particle spinors are orthogonal, eliminating density exchange. Prepare the antiparticle coherently at momenta $k_j$ obtained by $j=0,1,2$ cyclic permutations $(x,y,z)\mapsto(z,x,y)$ of $(-3,-1,1)\pi/32$. Each $k'_j=k_j+2p$ has magnitude $|k_j|$, giving resonant transverse exchange at pair energy $0.4924$.

We keep the leading resonant exchange between dressed pairs. In the common color frame of Sec.~\ref{sec:prwave-detector} project the outgoing pair itself onto the singlet. In the notation of Sec.~\ref{sec:prrecoil-motion} this keeps $I\operatorname{tr}_r M/\dim r$. To first order in the coupling to the uniform modes the correction carries a single traceless generator and drops out of this projection.

Use the color-singlet, generation-changing density $\sum_{j,c}\mathrm L_{1,r}^\dagger(p,c)\mathrm L_{2,r}(-k_j,c)$, selecting both momenta to exclude direct preparation of the final pair. Write $P(k)=u(k)u(k)^\dagger$ for the projector onto the normalized positive-energy spinor $u(k)$. A hole of physical momentum $k$ removes the negative-energy spinor at $-k$ with the same projector. The fermion filling the hole goes from $-k'_j$ to $-k_j$. By Eq.~\eqref{eq:pw-current} the outgoing row in hole spin space is proportional to
\begin{equation}
 b_j=u(p)^\dagger P(k_j)
 \left[\sum_i \big(u(-p)^\dagger J_i(p,-2p) u(p)\big)
 J_i(-k'_j,2p)\right]P(k'_j).
 \label{eq:prec-spin}
\end{equation}
To retain the relative phases, work in a fixed spin basis and represent a normalized hole of momentum $k'_j$ by $|j\rangle\otimes u(k'_j)^*$. Project the momentum factor onto $3^{-1/2}\sum_j e^{2\pi imj/3}|j\rangle$ and sum over final spin. This gives $I_m=\|\sum_j e^{-2\pi imj/3}b_j/3\|^2$, $m=0,1,2$. Source and detector must share a spatial origin to preserve interference between total momenta. The squared source overlap per direction and color is $D_p=u(p)^\dagger P(k_0)u(p)=(1-3/\sqrt{33})/2$. Normalizing the source and integrating resonant singlet exchange over time $t$ gives a coincidence probability in combination $m$ of
\begin{equation}
 \left(\frac{t g_0^2 C_r}{n^3|\widehat{2p}|^2}\right)^2\frac{I_m}{D_p}.
\end{equation}

For left-handed matter the $2\pi/3$ rotation about $p$ has spin matrix $U$ with eigenvalues $e^{\pm i\pi/3}$ on $u(\pm p)$. Rotating both currents in Eq.~\eqref{eq:prec-spin} gives $b_{j+1}=e^{-i\pi/3} b_j U^\dagger$. Thus $b_j u(-p)$ is constant while $b_j u(p)$ carries phase $e^{-2\pi i j/3}$. At this order only $m=0,2$ occur. We find $\sum_m I_m\simeq0.05081$ with fractions $(0.239,0,0.761)$. Exchanging the first two axes or reversing handedness interchanges the last two fractions. A vectorlike control with equal populations gives equal intensities there.

Setting $\varepsilon(r)=r$ and replacing $\widehat k$ by $k$ throughout gives the continuum reference. The lattice amplitude has $96.8\%$ of the continuum norm. The zero at $m=1$ tests the handedness of the coherently prepared channel. It cannot exclude mirror species absent from the source. Radiation, dephasing and imperfect momentum selection can populate $m=1$. In the $\mathbf{10}$ at $t=64a$ the summed probability is only $7.9\times10^{-12}$. The connected matrix element is more accessible than the event rate.

\SupplementSection{Fermion number in a gauge background with winding}{sec:prwind}

The sign and multiplicity of the light fermions produced by a topological transition test their handedness and gauge couplings. We vary the winding of a prescribed field at fixed electric and magnetic field norms, then let a pulse of weak gauge radiation evolve classically. Both experiments use gauge energies of order $1/(g_0^2L)$, far above the mirror threshold. Along each gauge history we evolve the matter with Eq.~\eqref{eq:pr-H} and estimate how much the detected light orbitals mix with the other matter fields.

\subsection{A cycle on the \texorpdfstring{$32^3$}{32 cubed} lattice}\label{sec:prwind-cycle}

To follow the flow out of the Dirac sea~\cite{AGP} we apply parallel electric and magnetic fields. In temporal gauge take traceless diagonal generators $H_B,H_E$ with integer entries in the fundamental. For $n=32$, $f=2\pi/n^2$ and integer coordinates $x,y,z$ from 0 to $n-1$, put
\begin{equation}
 U_y=e^{ifxH_B},\qquad U_x\big|_{x=n-1}=e^{-infyH_B},\qquad
 U_z=e^{2\pi i u H_E/n}.
 \label{eq:pt-field}
\end{equation}
Set all other $x$ links to unity and increase $u$ smoothly from 0 to 1 in time $128a$. The boundary link keeps every $xy$ plaquette equal to $e^{ifH_B}$. The gauge transformation $e^{-2\pi iz H_E/n}$ takes the initial links to the final ones. It depends only on $z$ in this frame with a magnetic transition function. The fluxes $2\pi H_B$ and $2\pi H_E$ through the $xy$ and $tz$ tori give $\nu=\operatorname{tr}_{\mathbf5}H_B H_E$ by Eq.~\eqref{eq:anom-index}. This index refers to the smooth interpolation, with no topological restriction on general lattice links.

A cut on ordinary momentum would depend on the gauge. Instead we select small eigenvalues of a discretization $\mathcal K$ of the continuum squared Weyl operator $\boldsymbol\pi^2+\boldsymbol\sigma\cdot\mathbf B$ at readout. In each representation let $T_i$ be the covariant forward shift including the fermion boundary sign, $D_i=2-T_i-T_i^\dagger$ and $B_z=(U_{xy}-U_{xy}^\dagger)/(2i)$ for the positively oriented plaquette based at the site in question. Define $B_x,B_y$ cyclically and count the original $\mathrm L$ fermions using
\begin{equation}
 \mathcal K=\sum_i(D_i+D_i^2/12+D_i^3/90)+\boldsymbol\sigma\cdot\mathbf B,
 \qquad P_{\rm det}=\mathbf1_{\{\mathcal K<.032\}},
 \qquad \mathcal N=\sum_A\mathrm L_A^\dagger P_{\rm det}\mathrm L_A .
 \label{eq:pt-count}
\end{equation}
The cubic polynomial cancels the first two errors in the small-momentum expansion of the Laplacian. The projector transforms covariantly, making the sum over generations $A$ gauge invariant in each multiplet. The cut accepts the first neutral shell near $.02891$, the lowest charged level near $.00964$ and the first charged doublet near $.02191$. It excludes the next charged doublet near $.03418$.

Take any matter state with spectral support within $.04/a$ of the unrestricted spectral infimum at the initial links. For $H_B=\operatorname{diag}(1,-1,0,0,0)$ the detector accepts 480 modes. We predict half filling initially, 150 in the $\mathbf{10}$ and 90 in the $\overline{\mathbf5}$. The table gives the predicted final readings. Subtract the initial readings to obtain the excesses of particles over holes.
\begin{equation}
\begin{array}{c|rrr}
\text{Diagonal of }H_E & \nu & \mathcal N_{10} & \mathcal N_{\bar5}\\ \hline
(-1,1,0,0,0) & -2 & 132 & 84 \\
(-1,0,1,0,0) & -1 & 141 & 87 \\
(0,0,1,-1,0) & 0 & 150 & 90 \\
(1,0,-1,0,0) & 1 & 159 & 93 \\
(1,-1,0,0,0) & 2 & 168 & 96 .
\end{array}
\label{eq:pt-flow}
\end{equation}
At each winding we estimate a probability below $2\times10^{-7}$ of an incorrect initial or final count. All rows have $\operatorname{tr}_{\mathbf5}H_E^2=2$. In the projected light problem below, four orbitals per generation in the lowest Landau level change energy sign between the endpoints at both $\nu=1$ and $\nu=0$. In the control at $\nu=0$ two change sign in each direction.

\subsection{The accuracy of the count}\label{sec:prwind-error}

We can follow the detected orbitals even when the pairing sector is strongly excited. Let $\mathcal H_m$ be the matter Hamiltonian in lattice units at fixed links. For an orbital $v$ of $\mathrm L$ and its creation operator $c^\dagger(v)$,
\begin{equation}
 [\mathcal H_m,c^\dagger(v)]=c^\dagger(h_{\mathrm L}v).
 \label{eq:pt-commute}
\end{equation}
Here $h_{\mathrm L}$ is the $\mathrm L$ column of the normal hopping $\mathcal W_U[D]$ of Eq.~\eqref{eq:pr-h}, including outputs on $\mathrm R$ and $\mathrm L'$. It is independent of $X$. The pairing, spectral function and fermion rotations act only on primed modes.

We can therefore estimate the error of following just a few $\mathrm L$ orbitals from the hopping out of their span. For fixed orthonormal columns $V$ in $\mathrm L$ evolve their coefficients by $V^\dagger h_{\mathrm L}V$. Define the leakage $\epsilon(\tau)=\|(1-VV^\dagger)h_{\mathrm L}(\tau)V\|$. For any normalized combination, integrating $\epsilon(\tau)$ in $\tau=t/a$ bounds the error in its creation operator. Differentiate in the interaction picture and use $\|c^\dagger(w)\|=\|w\|$. This requires no gap during the flight.

Let $\Pi$ project onto the specified initial spectral window and write $\epsilon=\epsilon(0)$. For a normalized mode $v$ of the initial compression with eigenvalue $E>.04$,
\begin{equation}
 \|c(v)\Pi\|\le\epsilon/(E-.04).
 \label{eq:pt-initial}
\end{equation}
Indeed, after subtracting the matter infimum, the adjoint commutator gives $(\mathcal H_m+E)Z-Z\mathcal H_m\Pi=R$ for $Z=c(v)\Pi$, with $\|R\|\le\epsilon$. Integrate $e^{-s(\mathcal H_m+E)}R e^{s\mathcal H_m}\Pi$ over $s\ge0$ to recover $Z$. For $E<-.04$ the same estimate with $|E|$ bounds $c^\dagger(v)\Pi$. This fixes the incoming occupations to the stated accuracy without computing the initial wave function.

\lead{Landau levels}
Only the lowest Landau level contributes to the net count. To see this, resolve each color weight by its eigenvalues $b,e\in\{0,\pm1\}$ under $H_B,H_E$. For $b=0$ the detector at either endpoint selects both spins at the eight momenta with components $\pm\pi/n$. Tracing any final wave back keeps $|k|<.5$, so the two spins form an exact block containing one fermion.

For $|b|=1$ the transverse magnetic translations satisfy $T_xT_y=e^{ibf}T_yT_x$. In the $T_x$ eigenbasis use eigenvalues $e^{ip_j}$, $p_j=jf$ reduced to $[-\pi,\pi)$, with $j$ modulo $n^2$. Choose phases so that $(T_y v)_j=v_{j-b}$. This works since $T_x^{n^2}=T_y^{n^2}=1$ including boundary signs. Use normalized oscillator waves $\phi_0(j)\propto e^{-p_j^2/(2f)}$ and $\phi_1(j)\propto p_j\phi_0(j)$, setting the odd wave to zero at $p_j=-\pi$. Label spin by $\sigma_z$. At each endpoint choose a gauge in which $U_z=1$. For each momentum $\pm\pi/n$ along $z$ the detector then selects, to high accuracy,
\begin{equation}
 (\phi_0,-b),\qquad
 \left\{(\phi_1,-b),(\phi_0,b)\right\}.
 \label{eq:pt-groups}
\end{equation}
In temporal gauge $p_z=(m+2eu)\pi/n$ for odd $m$. The initial compression to the doublet in braces has one negative and one positive eigenvalue. Up to the errors below, the doublet retains one fermion even if the levels mix. The single level has energy of sign $bp_z$ at the endpoints. Thus a final rung $m=\pm1$ in the gauge $U_z=1$ comes from rung $m-2e$. The gain per magnetized weight is
\begin{equation}
 \sum_{m=\pm1}\left[\mathbf1_{b(m-2e)<0}-\mathbf1_{bm<0}\right]=be .
 \label{eq:pt-index}
\end{equation}
There are six magnetized weights in the $\mathbf{10}$ and two in the $\overline{\mathbf5}$, each contributing six detector modes instead of sixteen. Summing $be$ gives the mixed quadratic traces of Eq.~\eqref{eq:anom-traces}. At $\nu=1$ the gains per generation occur in components $14,15,23$ of the $\mathbf{10}$ and $\bar1$ of the $\overline{\mathbf5}$, with zero total Cartan charge.

\lead{Numerical checks}
We first check the detector resolution. Tridiagonal elimination retaining the last site to close the periodic chain gives $0,1,2$ transverse nearest-neighbor Laplacian levels below $.0061,.0183,.0304$, respectively. The improved transverse Laplacian is larger, with Rayleigh quotients $.006136,.018408$ on the even and odd trials. Reflection separates the trials. Their span thus gives two levels below $.0304$, and the nearest-neighbor bound excludes a third. Divide each residual by the guaranteed spectral separation to bound the sine of the angle to its eigenvector. Adding the longitudinal eigenvalue and spin splitting $\pm\sin f$ gives Eq.~\eqref{eq:pt-groups}.

To check leakage with all hopping windings retained, use the $T_y$ eigenvectors $F_{jl}=e^{-ibfjl}/n$. With $x$ shifts leftmost the hopping matrix from the $y$ to the $x$ basis is $F_{jl}h_{\mathrm L}(p_j,p_l,p_z)$ for the folded free symbol. Reverse the order by exchanging bases and using $F^\dagger$. Transform to common bases and average. Commutativity of the longitudinal shifts makes this the six-order average.

Write $h_s(k)=-\boldsymbol\sigma\cdot\sin k$ and $h_0(k)=-\varepsilon(|k|)\boldsymbol\sigma\cdot\hat k$, taking $h_0(0)=0$. By Eq.~\eqref{eq:pr-rotation} the free column on $\mathrm L,\mathrm R,\mathrm L'_{\eta}$ is respectively
\[
 h_s+\cos^2\theta(h_0-h_s),\qquad \mu\sin\theta,\qquad
 \tfrac12 e^{ik\cdot\eta/4}\sin\theta\cos\theta(h_s-h_0).
\]
Here $d$ bounds the norm difference between detector and trial orbitals, $\epsilon_{\rm end}$ the leakage at $|p_z|=\pi/n,3\pi/n$ and $\epsilon_{\rm max}$ the leakage throughout $|p_z|\le3\pi/n$ on the trials.
\begin{equation}
\begin{array}{c|ccc|c}
 &d&\epsilon_{\rm end}&\epsilon_{\rm max}&
                 \text{minimum }|E|\text{ at endpoints}\\\hline
 \text{single}&<2.71\times10^{-8}&<2.0\times10^{-8}&<6.36\times10^{-8}&>.098\\
 \text{doublet}&<1.10\times10^{-7}&<1.1\times10^{-7}&<3.02\times10^{-7}&>.14
\end{array}
\label{eq:pt-errors}
\end{equation}
Combine doublet residuals in quadrature. On each of eight equal panels of width $w=3\pi/(8n)$ spanning $[0,3\pi/n]$, interpolate each residual vector at the 16 Chebyshev roots, removing the phase $e^{ip_z\eta_z/4}$ from each primed output. Reflection gives negative momenta. The maximum nodal residuals for the columns of Eq.~\eqref{eq:pt-groups} are approximately $(1.6465,9.9541,1.6465)\times10^{-8}$. Add $4\times10^{-9}$ per column for rounding and multiply by 2.775 for interpolation. Indeed the sum of absolute Lagrange polynomials is below 2.72778 on $\cos(j\pi/128)$ for $0\le j\le128$. Fixing signs at a maximum and applying Bernstein's second derivative inequality to the resulting degree-15 cosine polynomial costs a further factor $[1-(15\pi/256)^2/2]^{-1}$.

For the remainder multiply $2(w/4)^{16}$, the maximum modulus of the monic node polynomial, by the input $\ell^1$ norm (below 7 for even and 8 for odd in either basis) and by $256\,10^{16}+2048(48/\exp(1))^{16}$. The latter bounds the sixteenth longitudinal derivative of the spin column divided by $16!$. Apply Cauchy's estimate on disks of radius $.1$ on the plateaus and middle half of the switch in $q=(|k|-.5)/.7$. In this middle region $q$ changes by less than $.077$ since $|k|^2$ changes by at most $.069$. Thus the exponent of the switch has imaginary part below $\pi/2$ in magnitude. In the outer quarters let $v=\min(q,1-q)$. On a disk of radius $v/2$ the change in $q$ is at most $v/2$, so the departure from the adjoining plateau formula has norm below $2048\exp[-2/(3v)]$. Maximizing after multiplication by $(2/v)^{16}$ gives the second term.

With the tabulated bounds put $s=d+\epsilon_{\rm end}/(|E|-.04)$ in each group. We may measure each doublet's total in the basis transported by its compression. Summing $s^2$ and $(s+128\epsilon_{\rm max})^2$ over 48 single levels and 96 doublet orbitals gives failure bounds $p_i,p_f$ for separate initial and final experiments. The unnormalized projection onto correct initial counts changes the state by at most $\sqrt{p_i}$. Thus the sequential failure probability is at most $p_i+(\sqrt{p_i}+\sqrt{p_f})^2<1.67\times10^{-7}$. Production outside the detector is unrestricted.

We can check what the detector would see if fermion number were conserved. Switch off the $\mathrm R'$ pairing and the accompanying fermion rotations as in Sec.~\ref{sec:prmirror}, keeping the links fixed. The charged multiplet numbers summed over $\mathrm L,\mathrm R,\mathrm L',\mathrm R'$ are now conserved. The smooth spectral function preserves the number blocks and the remaining Majorana term acts only on singlets. The column $h_{\mathrm L}$ in Eq.~\eqref{eq:pt-commute} is unchanged, so the same counts obey the same failure bound for initial states within $.04/a$ of the new spectral infimum. For an initial state of definite multiplet numbers, every net gain in the detector now requires an equal loss outside it. The test measures the flow of light fermions but cannot distinguish these two ways of supplying them.

\subsection{Baryon and lepton number}\label{sec:prwind-subgroup}

The total counts in Eq.~\eqref{eq:pt-flow} can conceal a change in baryon and lepton number. Gauging $S(U(3)\times U(2))$ lets us count quarks and leptons separately. Here we restrict the links and electric generators in Eq.~\eqref{eq:pr-H}, retaining the fundamental plaquette trace. For $Y=\operatorname{diag}(-1/3,-1/3,-1/3,1/2,1/2)$ the normalized generator is $\sqrt{3/5}\,Y$, fixing $g_3=g_2=g_0$ and $g'=\sqrt{3/5}\,g_0$. The gauge Hamiltonian in Sec.~\ref{sec:sm} uses the enlarged representation $U\oplus\det U_{(2)}$ for independently adjustable gauge couplings. Either gauge Hamiltonian can be coupled to the matter term of Eq.~\eqref{eq:pr-H}. Its evolution on prescribed subgroup links is independent of that choice. Neither model includes a light Higgs or Standard Model Yukawa couplings.

The measurements here use the original $S^9$ rotors at zero temperature. At nonzero temperature the subgroup leaves too many rotor states at low energy. For the subgroup, $u_X=|X_4|^2+|X_5|^2$ is gauge invariant. Orthonormal functions of $u_X$ times a constant link wave function and the empty Fock state give infinitely many physical states of zero electric energy. The other terms are bounded at fixed volume, so Jensen's inequality gives a common positive lower bound on the diagonal elements of $e^{-\beta H}$ for any $\beta>0$. The thermal trace diverges. This issue affects neither $\mathrm{SU}(5)$ nor the finite rotor space in the proof of principle. At the end of Sec.~\ref{sec:prwind-pulse} we restrict each rotor to a single subgroup orbit to restore a finite heat trace and check the effect on the pulse measurement.

With $H_B=H_E=\operatorname{diag}(0,0,0,1,-1)$ we have weak winding two and $\Delta B=\Delta L_{\rm lep}=6$. The pure-color $\nu=1$ row of Eq.~\eqref{eq:pt-flow} gives zero net change in both measured charges. For comparison, the mixed-flux cycle studied in Sec.~\ref{sec:sm-c} has the same $\nu$ and gives $\Delta B=\Delta L_{\rm lep}=3$. To test the quotient in the gauge group~\cite{AnberPoppitz}, choose
\[
 H_B=\operatorname{diag}(1,0,0,-1,0),\qquad
 H_E=\operatorname{diag}(0,1,0,0,-1).
\]
The determinant line of the weak block has flux $-1$ on each flux torus. A direct-product lift with integer charges $6Y$ would require a sixth power, hence fluxes divisible by six. The traceless color and weak blocks and the hypercharge part contribute $-1/3,-1/2,5/6$ to $\nu$, respectively. Their sum vanishes. Yet summing Eq.~\eqref{eq:pt-index} separately for $(Q,u^c,d^c,\ell,e^c)$ gives $(-6,3,0,0,3)$ over three generations. Weighting by the charges of Sec.~\ref{sec:sm} gives $\Delta B=\Delta L_{\rm lep}=-3$ although neither multiplet changes its total count.

\subsection{A pulse of weak gauge radiation}\label{sec:prwind-pulse}

We now dispense with the external drive. The anomaly predicts the net charge for a vacuum transition. Radiation complicates this relation~\cite{KlinkhamerLee}. Even on a prescribed gauge history we need the real-time evolution of the fermion modes~\cite{Mace} to predict individual occupations. A detector can miss a quark or count only one member of a particle--antiparticle pair. For a specified incident wave we calculate the probability of finding $B=L_{\rm lep}=3$ in four momentum shells after one light-crossing time.

At fixed $n$ and flight time the pulse energy grows as $1/g_0^2$ while the matter Hamiltonian stays bounded. We keep the leading term as $g_0\to0$. With $h=g_0^2$ and scaled momenta $p_\ell^\alpha=hE_\ell^\alpha$ the Schr\"odinger equation reads
\begin{equation}
 ih\partial_\tau\Psi=
 \left[\tfrac12\sum_{\ell,\alpha}(p_\ell^\alpha)^2+
 2\sum_p(5-\operatorname{Re}\operatorname{tr} U_p)+h\mathcal H_m(U)\right]\Psi.
 \label{eq:pt-scaled}
\end{equation}
Take the matter vacuum at identity links and a Gaussian gauge packet centered there. In normal coordinates use variance $h/2$ in each direction and a linear phase for a transverse electric field. Project onto Gauss singlets and normalize. Gauge copies overlap appreciably only within $O(\sqrt h)$ of the phase-space stabilizer, which fixes the vacuum. In exponential coordinates transverse to the stabilizer the packet overlap phase has no linear term by Gauss's law and no quadratic term since inversion conjugates the overlap. The nearby copies therefore add coherently. For a phase-space gauge orbit of dimension $d$, both the squared projected norm and the integral of the absolute Gaussian envelope scale as $h^{d/2}$.

Inserting a smooth gauge phase-space observable times a bounded matter matrix in this overlap integral gives the same leading Gaussian weight, multiplied at each copy by the symbol there and the matrix element in the corresponding rotated vacuum. This follows by Taylor expansion on the packet scale. Dividing by the squared norm gives a classical average over gauge copies. A finite-rank projection on matter can approximate the rotated vacua uniformly because their orbit is compact. The common factor $h^{d/2}$ in the envelope and the norm keeps the error small after normalization.

The first two terms in Eq.~\eqref{eq:pt-scaled} generate the source-free classical flow. In their interaction picture $h$ cancels from the evolution of matter, including the pairing field. For smooth finite matrices the leading symbol of each interaction is the matrix evaluated along this flow. Indeed, use a smooth energy cutoff equal to one near the orbit. On its compact support the commutator of a smooth observable with the pure gauge Hamiltonian, divided by $i h$, has the Poisson bracket as symbol up to $O(h)$. Integrating the Heisenberg equation along the classical flow leaves an $O(h)$ error at fixed time. For finitely many insertions the leading symbols multiply in time order.

At fixed volume $\mathcal H_m$ is bounded and strongly continuous in the links by dominated convergence for generic lists of orientations. Its action on any compact set of matter vectors can be approximated uniformly in the links by smooth finite-rank matrices. At each fixed Dyson order the images of the rotated vacua under that many matter insertions at arbitrary links form a compact set. Successively approximate the initial family and the action of each insertion on the finite-dimensional space retained at the preceding step. Free gauge propagation preserves every such matter space. The Dyson series has a summable majorant independent of $h$. Thus for finite-rank tests the limiting matter evolution is the quantum evolution on each classical trajectory. Its unit norm permits removal of the matter cutoffs for bounded detectors continuous near the final orbit. Gauge-invariant readings agree on all copies.

\lead{Incident wave}
To identify outgoing particles we chose the wave using gauge observables alone, aiming for nearly flat links again at $\tau=n$. Set $U_i(\mathbf x,0)=1$. In the weak block write $\dot U_i U_i^\dagger=\mathrm i\sum_{\alpha=1}^3 v_{i\alpha}\sigma_\alpha^T$, so $p_i^\alpha=2v_{i\alpha}$ in the basis $\sigma_\alpha^T/2$. At $\tau=0$ use shifted link midpoints,
\begin{equation}
 v_{i\alpha}(\mathbf x)=\frac{\sqrt{32/n}}{n^{3/2}}\sum_{\mathbf m,r}
 A_r\, C^{(r)}_{i\alpha}(\mathbf m)
 \exp\left[\frac{2\pi \mathrm i}{n}\mathbf m\cdot
 \left(\mathbf x+\tfrac12(1,1,1)+\tfrac12\mathbf e_i\right)\right].
 \label{eq:pt-pulse}
\end{equation}
To construct the orthonormal tensors $C^{(r)}$, take triples $\mathbf m_0$ of nondecreasing nonnegative integers with $|\mathbf m_0|\le4.2$ in lexicographic order. For each triple take $(j,l,s)$ in lexicographic order with $j,l=1,2,3$ and $s=0,1$. Start each tensor at zero. For each proper cubic rotation $R$ add $\mathrm i^s R\mathbf e_j(R\mathbf e_l)^T$ at $\mathbf m=R\mathbf m_0$ and its complex conjugate at $-\mathbf m$. To impose Gauss's law project the first index perpendicular to $(\sin(\pi m_i/n))_{i=1}^3$ for $\mathbf m\ne0$. Apply Gram--Schmidt in this order, using the real part of the Frobenius inner product summed over all momenta, discarding residuals of norm below $10^{-8}$. Read the 81 real coefficients $A_r$ across the rows. We retain the input precision to specify the same pulse in the resolution tests.
\begin{center}
\footnotesize\setlength{\tabcolsep}{2pt}
\begin{tabular}{@{}*{5}{r}@{}}
$.09551404601019417$&$1.3053628420065235$&$-.6777769735501434$&$.3145147204522595$&$-.11149094322944633$\\
$-.053330016229141755$&$-.0746624107395944$&$.008443453010100696$&$-.0026158406956022454$&$-.11189378126475921$\\
$.35292662911463196$&$-.7544797666484873$&$-.3832118285760885$&$-.3116688716422396$&$.09976685852285797$\\
$.04831931334460582$&$-.1989188555188252$&$-.029568305335270925$&$.11175495065983775$&$-.08217186940220847$\\
$-.02305183949802205$&$.007678736436770674$&$-.025798375025898806$&$-.01438949496611411$&$-.011513747647291971$\\
$.010161627783164599$&$-.0005162472605871589$&$.015190115103899797$&$-.022964275745538422$&$-.00619540533620717$\\
$-.01866948032370745$&$.14143083709481674$&$-.08251282511785339$&$-.0911646628177815$&$.02422285645536148$\\
$-.0305880085087688$&$.002048782886972517$&$.018084118356109104$&$.01597421853471406$&$.019546060673812288$\\
$-.012160864603902841$&$.33512145219141426$&$.14554695668383263$&$.1652039898395424$&$-.03573006828094089$\\
$-.06458115164261485$&$-.44434222057152967$&$-.14202026151552904$&$-.08840911595318161$&$.060855742252958714$\\
$-.020191004465346045$&$-.02328184571190797$&$-.023296902438037875$&$.013801320635438017$&$-.024106370593243973$\\
$-.17102938056391384$&$.10680127779142602$&$.09925758803118583$&$-.014045182930454113$&$.08449699342617094$\\
$-.005878082063736776$&$-.001443933994110171$&$.0030264812133841655$&$-.008393082727738805$&$-.017991663055691238$\\
$-.015604859721799536$&$.01822721024847172$&$.009923368568010332$&$-.04898280162555335$&$-.008747142016445348$\\
$.022425678401385027$&$-.001043047957666918$&$.031455222787714315$&$-.003647194312099965$&$-.005529473254474534$\\
$-.012009103768697106$&$-.0037472891866762526$&$-.0107362025509557$&$-.0027942053667193824$&$-.0132902441490051$\\
$.0121784288761049$\\
\end{tabular}
\end{center}
Parseval gives energy $64\sum_r A_r^2/(g_0^2 L)$, or $7.63/(g_0^2 a)$ at $n=32$. On sides 32, 48 and 64 use the fourth-order evolution below with step $.25$ on the full lattice. Fit $g_xg_{x+\mathbf e_i}^\dagger$ to the final links by least squares, starting at $g_x=q_x^2$ with $q_x\propto 1-\mathrm i\sum_j\sigma_j^T\cot[\pi(x_j+1/2)/n]/\sqrt3$ normalized to $\mathrm{SU}(2)$. For 20 iterations take the backward divergence of the anti-Hermitian part of $g_x^\dagger U_i(x)g_{x+\mathbf e_i}$, apply the inverse positive free Laplacian with its zero mode removed, and right multiply $g_x$ by the exponential of the result. The root mean square link errors are below $.00075$ in operator norm. Neighboring $g_x$ differ by less than $.291$, so we can normalize the affine interpolant on each of the six coordinate-order tetrahedra per cube. On each of these three lattices the fitted map $g^\dagger\colon T^3\to S^3$ has degree $+1$, counting oriented preimages of a regular value in the basis $(1,\mathrm i\boldsymbol\sigma)$.

Electric radiation remains. We estimate the integrated topological charges along the open histories on sides 32, 48 and 64 to be $.993,.997,.998$, respectively. Use Simpson quadrature on 32 intervals for $\sum_{x,i}\operatorname{tr}[(\dot U_i U_i^\dagger/\mathrm i)_{\rm av} B_i]/(4\pi^2)$ with $B_i$ as in Eq.~\eqref{eq:pt-count} in the fundamental. Average incoming and outgoing normal fields at each plaquette corner, transporting all four averages to its base.

\lead{Finite momentum acceptance}
To compare fixed physical wavelengths at different $a$, use the final links to define momentum. For a species of dimension $d_c$ take the lowest $d_c$ globally orthonormal eigenvectors of the periodic covariant Laplacian. At each site form the $d_c\times d_c$ matrix of their values. Its unitary polar factor turns antiperiodic plane waves into detector orbitals. The lowest subspace is isolated and the matrices nonsingular at readout. A common basis change drops out of the species count. Here the frame uses the lowest weak doublet and constant spectator colors.

On the two larger lattices, $n=128,192$, we calculate the detector acceptance. We select $\mathrm L$ modes with momenta $\pi\mathbf k/L$, $\mathbf k$ odd in each component and $\mathbf k^2=3,11,19,27$. The shells give $8+24+24+32=88$ momenta, hence 352 modes per weak doublet including spin. Subtract the sea count of 176. The selected weak singlets propagate freely ($\sqrt{27}\pi/n<.5$), retaining vacuum occupations. We need nine excess quarks among nine quark doublets and three excess leptons among three lepton doublets.

We follow the accepted orbitals backwards to measure their overlap with filled states. We first approximate $h_{\mathrm L}$ by a short-range hopping and estimate the error below. With $\Delta(k)=\sum_i(2-2\cos k_i)$, gauge the symbol
\[
 h_{\rm loc}(k)=\tfrac43 h_s(k)-\tfrac16h_s(2k)-\tfrac1{24}\{\Delta(k),h_s(k)\}
\]
by the path average of Sec.~\ref{sec:practical}. Its dispersion matches Eq.~\eqref{eq:pr-light} through cubic order. Denote the polar isometry of the evolved columns by $W(\tau)$. Let $P_-$ project onto filled $\mathrm L$ modes with $|k|<.5$ at identity links. Initially treating higher momenta as empty gives the generating function for the excess count of one doublet~\cite{Klich},
\begin{equation}
 G(z)=z^{-176}\det[1-F+zF],\qquad F=W(0)^\dagger P_- W(0).
 \label{eq:pt-law}
\end{equation}
In the eigenbasis of $F$ the occupations are independent with means equal to its eigenvalues $\lambda_i$. The weak antidoublet is equivalent to the doublet. In this approximation the doublets evolve independently. We require the two total excesses, allowing one doublet to make up a deficit in another. The reference probability is $([z^9]G^9)([z^3]G^3)$, where brackets extract a coefficient. We obtain $.7848$ on $128^3$ and $.7849$ on $192^3$ at fixed $L$. For instance, on $192^3$ a doublet gives zero, one and two excess fermions with probabilities $.01349,.97940,.00700$.

\lead{Restoring the microscopic matter}
The pairing and rotor moves commute with the $\mathrm L$ detector fields. At fixed smearing the first time derivative of each $\mathrm L$ field thus involves only the microscopic hopping. We track the amplitude for hopping out of the detector, including into $\mathrm R$ and $\mathrm L'$, allowing arbitrary evolution of the unobserved matter. Switching off pairing as in Sec.~\ref{sec:prmirror-charged} leaves both the initial light sea used in the calculation and the hopping out of the detector unchanged. This control therefore gives the same reference probability in Eq.~\eqref{eq:pt-law}. Neither calculation assumes that mirror production is suppressed.

First restore the initial occupations at larger momenta. At identity links all $\mathrm L$ modes belong to the number-conserving quadratic sector independent of $X$ (Sec.~\ref{sec:practical-flat}). Their reduced state is Gaussian. Compressing the filled projector of Eqs.~\eqref{eq:pr-rotation} and \eqref{eq:pr-mass} to $\mathrm L$ gives the covariance
$[1+\cos^2\theta\,\boldsymbol\sigma\cdot\hat k-\sin^2\theta\,h_s(k)/\sqrt{1+\Delta(k)}]/2$. It equals $P_-$ below $.5$ and lies between zero and one above. Thus in the exact initial vacuum $F$ acquires a positive correction of trace at most
$u_h=\|\mathbf1_{|k|\ge.5}W(0)\|_{\rm F}^2<10^{-9}$ per doublet, with $\|\cdot\|_{\rm F}$ the Frobenius norm. Ordered eigenvalues can only increase. Drawing each occupation with a common uniform random number for the two distributions bounds the change of any event probability by $12u_h$.

In a basis moving with the detector orbitals one must subtract the motion of the basis itself. By Eq.~\eqref{eq:pt-commute} the coupling to the complement is $(1-WW^\dagger)(h_{\mathrm L}W-i\partial_\tau W)$. For comparison omit only this coupling and its adjoint. Internal hopping preserves each species count. Start in the basis diagonalizing the corrected covariance and transport it with the internal hopping. Most modes in this basis are almost full or almost empty. To exploit Pauli exclusion in estimating the omitted hopping, let $M$ count deviations from each mode's more probable initial occupation in one generation. Independence initially and conservation in this comparison give
\[
 \langle M\rangle\le d_M,\qquad
 \langle M(M-1)\rangle\le d_M^2,\qquad
 d_M=4\left[u_h+\sum_i\min(\lambda_i,1-\lambda_i)\right],
\]
where $i$ runs over one doublet and four doublets comprise one generation.

Let $b$ be the Frobenius norm of the omitted one-body coupling out of all four doublets. Write the missing Fock space hopping as $J+J^\dagger$, where $J$ raises $M$. On the $m$-deviation sector its norm is at most $b\sqrt{m+1}$ by Cauchy--Schwarz over the $m+1$ possible predecessors of a final pattern. The adjoint has norm at most $b\sqrt m$. For the comparison state $\psi$, summing over sectors gives $|\langle J\psi,J^\dagger\psi\rangle|\le b^2\sqrt{\langle M(M-1)\rangle}$. Thus the standard deviation of $J+J^\dagger$ is at most $b\sqrt{1+4d_M}$. In the interaction picture of the exact evolution this bounds the speed of the comparison state up to phase, hence the rate of change of $\arccos|\langle\psi_{\rm exact},\psi\rangle|$. Adding four doublets in quadrature gives $\int b\,d\tau\le2\delta$ for a one-doublet bound
\begin{equation}
 \delta\ \ge\ \int_0^n\|i\partial_\tau W-h_{\mathrm L}W\|_{\rm F}\,d\tau .
 \label{eq:pt-residual}
\end{equation}
We include the errors in the frames at both ends in the allowance for $\delta$.

On a prescribed trajectory the three generations evolve independently, so their overlap amplitudes multiply. By Cauchy--Schwarz on each outcome, measurement cannot increase the angle. Thus after allowing $12u_h$ in the reference probability, the additional change in $\arccos\sqrt{\Pr(B=L_{\rm lep}=3)}$ is at most $\arccos[\cos^3(2\delta\sqrt{1+4d_M})]$. On $192^3$ we find $d_M<.084$.

For the opposite sign, in the reference distribution the most probable occupation pattern of a doublet has probability at least $1-\sum_i\min(\lambda_i,1-\lambda_i)>.979$. Since the probability of excess $+1$ is $.97940$, this pattern must give that excess. Obtaining $B=L_{\rm lep}=-3$ requires changing the summed excess from $+12$ to $-12$, hence at least 24 individual occupation changes. The mean number of deviations from the twelve most probable patterns is below $.252$. By independence, the expected number of sets of 24 deviations is bounded by $.252^{24}/24!$, which also bounds the reference probability. Allow $12u_h$ as before.

Using the numerical allowance $\delta=.006$ from the sampling and convergence tests below gives an angular error of about $.024$ radians. We thus estimate a probability of $76$--$81\%$ for $B=L_{\rm lep}=3$ and below $.06\%$ for $B=L_{\rm lep}=-3$ in this leading semiclassical calculation. The allowance has no assigned confidence level.

\lead{Numerical resolution}
The pulse is smooth in our temporal gauge. We evolve fields at the centers of $24^3$ equal cubes, then test Eq.~\eqref{eq:pt-residual} on the physical lattice so that the error includes modes missing from the coarse grid. Use trigonometric interpolation for one physical lattice shift, antiperiodic for fermions and periodic with a cosine at the Nyquist frequency for links. Writing $S_i$ for the shift in direction $i$, we use $T_i=U_iS_i$ and $T_i^\dagger=S_i^\dagger U_i^\dagger$. For the incoming plaquette force we transport the force to the other end of the link before applying the backward shift. Normalize plaquettes in the force calculation and links on returning to the physical lattice. For fermions include the factor $(24/n)^{3/2}$ in this last interpolation to preserve norms. On the coarse grid use the squared covariant gradient $\sum_i(1-T_i)^\dagger(1-T_i)$ with periodic interpolated shifts for the detector frame.

Take 192 steps, each a symmetric fourth-order composition of leapfrog steps with fractions $u,1-2u,u$ where $u=1/(2-2^{1/3})$. Between two half steps of link motion, update the electric field by the plaquette force and take a fermion leapfrog step. Write weak and spin indices as rows and columns. In the basis $(1,\mathrm i\boldsymbol\sigma^T)$ update real coefficients for a half step, imaginary ones for a full step, then real ones for a half step. For this backward evolution $S$, keep the complex-linear part $[S(v)-iS(iv)]/2$ on each orbital $v$. For the count we evolve the four weak and spin states at one momentum in each of five orbits, then reconstruct the other columns by proper cubic rotations. For the residual we evolve random superpositions of all the columns directly. We estimate the difference below.

In time, interpolate the link components and the complex-linear orbital columns separately by degree-nine polynomials through the nearest ten step values, using one-sided sets at the ends. Differentiate the orbital interpolant. Evaluate the links, orbitals and orbital derivatives on the physical grid by the spatial interpolation above. Write $V$ for the directly evolved columns and $\widetilde V$ for those reconstructed by rotations. We estimate the residual of $V$ before polar normalization and join the two polar frames at $\tau=0$, where Eq.~\eqref{eq:pt-law} uses the reconstructed frame.

\lead{Sampling the residual}
A random superposition lets us estimate how much all 352 orbitals together contribute to the residual. Draw six uniform times independently in each quarter of the flight, with one new vector $\xi$ of independent uniform fourth roots of unity per time. For any matrix $A$ with 352 columns, $\mathbb E\|A\xi\|^2=\|A\|_{\rm F}^2$. Evaluate the local contribution $(i\partial_\tau-h_{\rm loc})V\xi$ directly.

The long-range remainder involves paths that can wind around the lattice. We sum the hops along one axis by Fourier transformation and sample the two transverse displacements. Split the symbol of $h_{\mathrm L}-h_{\rm loc}$ among axes $i$ in proportion to
\[
 d_i^2\exp[-.4\,\Delta(k)/d_i],\qquad d_i=2-2\cos k_i ,
\]
with zero weight when $d_i=0$ and zero discrepancy at the origin. This suppresses the contribution assigned to an axis at small line momentum. Fourier transform each part in the two transverse directions. At line momentum $p$ and transverse displacement $(v,w)$ of length $r$, let $\rho(p,v,w)$ combine in quadrature the modulus of the $\mathrm R$ mass and the Frobenius norms of the $\mathrm L$ and four $\mathrm L'$ spin matrices after this transform. It bounds the spin operator norm. The longitudinal $\eta$ phase drops out, and all four transverse sign pairs occur.

For example, for axis $y$ in order $xyz$ with $T_y=e^{iK_y}$, the output norm on $\psi=V\xi$ is bounded by $\sum_{v,w}\|\rho(K_y,v,w)T_z^w\psi\|$ since $T_x^v$ is unitary. Diagonalize the line holonomy and Fourier transform with shifted momenta, retaining all longitudinal windings. We rotate each axis term to $x$ on the physical gauge trajectory, which has exact cubic symmetry. Only then do we substitute interpolated links and use the unrotated detector columns in the Frobenius norm. We estimate both errors below. According as the axis comes first, second or last in the path order, the inputs to $\rho(K_x,v,w)$ are $T_y^vT_z^w\psi,T_z^w\psi,\psi$ after relabeling coordinates and signs. The rotation relates sums over the full detector. An individual random draw need have no such symmetry.

Use $N$ Fourier points per transverse axis with signed displacements $-N/2,\ldots,N/2-1$, assigning the Nyquist coefficient to the negative displacement. Tabulate $\rho$ at $N+1$ equally spaced line momenta from 0 to $\pi$ and use Catmull--Rom interpolation with reflection at both ends. We used 16-point Gauss--Legendre quadrature in Eq.~\eqref{eq:pr-light} where the light column depends on it, storing $\rho$ in single precision after double-precision computation. Within each bin of fixed $\lfloor\log_2(1+r)\rfloor$ sample with replacement using probabilities $\pi_{vw}$ proportional to
\[
 (1+r^2/36)\max_{j=2,5,8,\ldots\le N}
 \frac{\rho(\pi j/N,v,w)}{(2+328j/N)^4}.
\]

For each axis and bin take the norm of the output on a uniform line, multiply by $n$ for spatial sampling and divide by $\pi_{vw}$. For the local contribution use just the spatial factor ($n^{3/2}$ on a single site). Denote these random quantities by $Z_c$, with $c$ running over axis-bin pairs and the one local term. With exact Fourier coefficients and exact expectations, Cauchy--Schwarz bounds the integrated residual by the sum of the root mean squares times the duration. We estimate these expectations by sampling. With $R$ times per quarter and $Q_{cjr}$ the mean of $Z_c^2$ over spatial and displacement draws at time $r$ of quarter $j$, use
\[
 D_{\rm samp}=n\sum_c\sqrt{\frac14\sum_{j=0}^3\frac1R\sum_{r=1}^R Q_{cjr}}.
\]
For the stratified jackknife form $D_{jr}$ by omitting that time, retaining equal quarter weights. With $\bar D_j=R^{-1}\sum_r D_{jr}$ estimate variance and bias by
\[
 \frac{R-1}{R}\sum_{j,r}(D_{jr}-\bar D_j)^2,\qquad
 (R-1)\sum_j(\bar D_j-D_{\rm samp}).
\]

\lead{Reproducing the draws}
For the two sizes we used different spatial samplers. Use NumPy's \texttt{default\_rng} (PCG64) for each stream. Integer draws are uniform from zero up to the specified limit, excluded, with 64-bit output unless stated. A seed draw uses limit $2^{60}$ and initializes a fresh stream. Starting with seed 313818 for $n=128$ and 313819 for $n=192$, loop over six repetitions, then quarters $j=0,\ldots,3$ measured backwards from readout. Draw four seeds per pair in order for the phases, time, lines and local sites. Use $\tau=n[1-(j+u_t)/4]$ with one uniform $u_t$ on $[0,1)$. For $\xi$ use $i^k$ with $k$ drawn below four, ordered by shell, lexicographic momentum, weak index and spin, last index fastest. On the coarse grid use phase $\exp(i\pi\mathbf k\cdot\mathbf x/24)$ for integer grid indices $\mathbf x$ starting at zero. For these draws the unit quaternions along the spatial means of the coarse polar frames in the basis $(1,i\boldsymbol\sigma^T)$ were, up to overall sign,
\[
 (.99962438,-.02097529,-.01371439,-.01109277),\qquad
 (.99961740,-.02113635,-.01386003,-.01123456)
\]
for sides 128 and 192. The mean direction fixes the common weak basis for the random superposition.

Use increasing bin order and inverse cumulative sampling in row-major FFT order $(v\bmod N,w\bmod N)$. Reuse a draw for the three axes. On side 128 restart the line stream for each $N$. In each bin draw 96 displacements, then 96 uniform line indices $ny+z$. For the local term draw 96 uniform site indices $n^2x+ny+z$ as 32-bit integers from the fourth stream. On side 192 draw four pairs $(y,z)$ uniformly from the line stream, each immediately followed by a seed draw. For each pair restart that seed at each $N$. In each bin draw 24 displacements followed by 24 unused line indices below $n^2$. Use lines at $(y-v,z)$ for $T_y^vT_z^w\psi$ and $(y,z)$ for the other two inputs and the local term. The fourth stream is unused. Restarting streams shares the uniforms across resolutions, though changed probabilities can select different displacements.

\lead{Convergence tests}
The reference probabilities $P_+$ for $B=L_{\rm lep}=3$ are close on the two lattices. Yet the long-range residual falls by a factor of 31 on the larger lattice. We give both parts of $D_{\rm samp}$ at $N=256$ and the standard error of their sum.
\[
\begin{array}{c|ccc|rrr}
 n & P_+ & d_M & u_h & \text{local} & \text{long range} & \text{standard error}\\\hline
 128 & .78477 & .08373 & 4.0\times10^{-11} & .000903 & .04087 & .00124\\
 192 & .78494 & .08365 & 7.5\times10^{-19} & .000929 & .001314 & .000062
\end{array}
\]
The values of $u_h$ come from projecting the evolved columns directly onto $|k|\ge .5$ at the initial time. We allow $10^{-9}$ for this term in both probability estimates. At $n=128$ the long-range term is $.04084$ at $N=128$ and $.04087$ at $N=512$. At $n=192$ it is $.001242$ at $N=128$.

To test the Fourier resolution on side 192 we also evaluated the difference of the two interpolated multipliers on identical displaced lines. Set the coarse multiplier to zero for displacements outside its grid. Sample in the finer bins using the sum of the two separately normalized displacement weights before binning. With seed 313821 use four repetitions of the four quarters. Draw $u_t$ and a phase seed in that order, then for each of three uniform pairs $(y,z)$ draw 32 displacements per bin for $128\to256$ and then for $256\to512$, all from the same stream except the phases. Applying the same rms estimate to the differences gives $.000301$ and $.000039$, respectively. We allow $.0003$ at $N=256$, about eight times the latter change.

To check gauge evolution repeat the residual calculation with sixth-order links at the same 192 steps, keeping the fourth-order orbitals and derivatives. Use seven symmetric leapfrog fractions summing to one, starting with $.7845136104775573$, $.2355732133593581$, $-1.177679984178871$. On both sizes use seed 313820 with four repetitions and the four-line sampler, fixing times, phases, lines and displacements across the two integrators. Apply the rms and jackknife formulas to $(\sqrt{Q_{cjr}^{(6)}}-\sqrt{Q_{cjr}^{(4)}})^2$ in place of $Q_{cjr}$. The estimated changes at $N=256$ are $.000017$ on side 128 and $.000016$ on side 192. For the latter we allow $.000035$ including three standard errors and the estimated bias. For the main estimate on side 192 also add three standard errors and the magnitude of the bias ($.000002$). Taking the larger combined estimate at $N=128,256$ and adding the Fourier allowance gives $.002765$ before the corrections for interpolation and polar normalization.

Let $D$ include the link and rotation errors below. For $D<1$, the least singular value of $V(\tau)$ is at least one minus the residual integrated from readout, by comparison with unitary evolution. In the interaction picture the Frobenius sensitivity of the polar factor is bounded by the inverse least singular value. Integration therefore gives at most $-\log(1-D)$ for the normalized path.

\lead{Detector and link errors}
We must also compare the final orbitals with those defined by the full-lattice Laplacian. Interpolate the unnormalized lowest weak pair from the sixth-order calculation and normalize its columns globally. In quaternion form the two site singular values coincide. In units of $n^{-3/2}$ their minima before sitewise normalization are $.999906$ and $.999903$ on sides 128 and 192. Let $e$ be the coarse eigenvalue and $r_e$ the full-lattice residual norm per column. A lower estimate for the next eigenvalue is
\[
 \lambda_* = \Big[2\sin(\pi/n)-\Big(\sum_i\max_x\|1- f_x^\dagger U_i(x) f_{x+\mathbf e_i}\|^2\Big)^{1/2}\Big]_+^2 ,
\]
where $f$ is the sitewise polar frame. This follows by comparing the covariant gradient in that frame with the free gradient and bounding the change in its singular values. The residual gives a column error of at most $\sqrt2\,r_e/(\lambda_*-e)$ after a common weak rotation. On side 192, $r_e\simeq3.88\times10^{-10}$ and $\lambda_*-e>.001$. Even concentrating this column error at a single site lowers the minimum by at most $n^{3/2}\sqrt2\,r_e/(\lambda_*-e)$ in the same units, leaving it above $.9984$.

For a change in a quaternion, normalization costs at most twice the change divided by the original norm. Apply this to the column error and align the coarse frame with $f$ by a common weak rotation. Remove its Nyquist components, adding their rms norm separately, and compare the interpolated remainder with $f$ in spatial rms. Multiply these errors by $\sqrt{352}$. There is a further error because multiplying by the plane wave before interpolation folds the shifted Fourier series back into the coarse band. For each orbital sum the squared Fourier amplitudes shifted outside the band. Add the square root of twice the sum over orbitals to the norm error. The factor two counts the missing and folded modes. For Frobenius distance $s$ between the two sets of detector columns, the polar factor along their straight interpolation has length at most $2\operatorname{atanh}(s/2)$, since the least squared singular value at fraction $t$ is at least $1-t(1-t)s^2$. This adds $.0000164$ and $.0000236$ on sides 128 and 192.

Finally refine the sixth-order gauge calculation from $24^3$ samples and 192 steps to $32^3$ and 288, then $36^3$ and 384. At $\tau=jn/8$, $j=1,\ldots,8$, add both link differences from the finest field, including the finer pair as an estimate of remaining discretization error. Double this sum as a margin for extrapolation. For the spatial rms use $80^3$ samples of the unnormalized interpolants, exact for their squared differences by Fourier support. For maxima the trigonometric Bernstein inequality in each axis gives a factor $\sec^3(18\pi/80)$ on the sampled maximum. For normalization divide each difference by a lower estimate of the geometric mean of the two norms, bounding the scalar components' departures from one in the same way. On side 192 the resulting rms per direction is at most $8.6\times10^{-10}$ at the sampled times.

To propagate the link errors we count one error per step of each path. Since we rotate the terms separately, we must also estimate their Fourier coefficients separately. Let $K_j^b$ be the hopping matrix at displacement $j$ for $b={\rm loc},x,y,z$, the local term and the three parts of the remainder. On Fourier grids of side 128, 192 and 256 we find
\[
 \sum_{b,j}|j|_1\|K_j^b\|=123.81,\ 124.14,\ 124.20 .
\]
We allow 150 for this sum and 8 for $\sum_j\|K_j^x\|$ (about $6.65$ on all three grids).

Cyclic permutations remain symmetries on the coarse grid. The other path orders require one further rotation $R:(x,y,z)\mapsto(-x,z,y)$ about the center of the box. To test it, choose the weak basis so that the mean detector frame is a positive multiple of the identity. Rotate the plane waves before applying this frame and evolving. Compare the result with rotating the evolved orbital. In the quaternion basis $R$ also rotates the three vector components. Using four phase draws as above with seeds 0 through 3, we find that the rms norm of the difference stays below $8\times10^{-8}$ at all 193 time nodes on side 192. We allow $\epsilon_R=2\times10^{-7}$ for the corresponding Frobenius norm. Only half the path orders need $R$, so the three axis terms cost $3n\cdot8\epsilon_R/2$ in our estimate.

Any proper cubic rotation uses at most three factors of $R$ interspersed with cyclic permutations. With this allowance we estimate $\|V-\widetilde V\|_{\rm F}\le 3\sqrt{24}\,\epsilon_R$ by summing squares over at most 24 rotations. This costs less than $.000004$ in joining the initial polar frames, allowing for the inverse least singular value.

To estimate $n^{3/2}\max_x\|\widetilde V(x)\|_{\rm F}$, take the unitary spatial Fourier transform of each representative block with antiperiodic boundary conditions. Use the first momentum in lexicographic order in each orbit, both helicities and the weak basis specified for the phase draws. For each column sum the absolute Fourier amplitudes component by component in the orthonormal quaternion basis. Add the squares of these sums with the orbit multiplicities and take the square root. This bounds the maximum by the triangle inequality. We find a peak below 76 at the same time nodes. The correction for $V-\widetilde V$ is at most $24^{3/2}\|V-\widetilde V\|_{\rm F}$ by Fourier support. Allowing 100 for the resulting factor and using the peak rms link error throughout gives
\[
 D\simeq .002765 + \tfrac32 n\cdot8\epsilon_R
       + n\cdot150\cdot100\cdot8.6\times10^{-10}
       \simeq .00570 .
\]

At readout a maximum link error of $2.1\times10^{-8}$ changes the covariant gradient by at most $\epsilon_g=\sqrt3\,(2.1\times10^{-8})$. The sine between lowest subspaces is at most $\epsilon_g/(\sqrt{\lambda_*}-\sqrt{e+r_e}-\epsilon_g)$ by singular subspace perturbation. Allow $2\sqrt{2\cdot352}/.9984$ times this for site normalization and all detector columns, about $.00006$ more. Adding both frame errors to $-\log(1-D)$ gives about $.00581$ on $192^3$. We round up to $\delta=.006$. As a check on time interpolation we also doubled the number of steps on the $24^3$ grid, withholding the extra midpoints from the link interpolant. We checked the first and last midpoints and every twelfth one starting from the first. Carrying twice the largest observed error through the entire flight would add less than $1.1\times10^{-8}$ to $\delta$. These sampling and refinement tests give no uniform bound in time.

\lead{Scope of the prediction}
Mirror and rotor excitations can accompany the charge. The probability for this pulse excludes quantum spread and matter backreaction at finite coupling and gives no vacuum transition rate.

To test the sensitivity of the count to the pulse strength we varied the amplitude of the initial electric field $p_0$. This probes a single direction in the wave packet. At $n=192$ the scaled electric field has $\|p_0\|=(128\sum_r A_r^2/n)^{1/2}\simeq1.595$. For link variance $h/2$ its fractional rms width is $\sqrt{h/2}/\|p_0\|=.00443$ at $g_0=.01$. Linearized Gauss projection preserves this mode since $p_0$ is transverse and orthogonal to infinitesimal gauge rotations of itself. Recomputing the light evolution and detector one width below and above the central amplitude gives $76.9\%$ and $77.2\%$, against $78.5\%$ centrally.

The widths of the spectator modes pose a separate problem for preparation at finite coupling. At the initial identity links the $18(n^3-1)$ nonuniform transverse color and hypercharge modes have the free quadratic Hamiltonian. In a minimum-uncertainty Gaussian with link variance $sh$ each carries excess energy $(2s\omega_k-1)^2/(8sa)$ above its vacuum, with $\omega_k=|\widehat k|$. Average $\omega_k^2$ over nonzero momenta. At $n=192$, $g_0=.01$ the sum is $5.6\times10^3$ times the pulse energy for $s=1/2$ and 310 times for the minimizing common width $s=1/(2\sqrt{\langle\omega_k^2\rangle})$. At fixed $n$ the spectator excess stays finite as $g_0$ tends to zero, whereas the pulse energy grows as $1/g_0^2$. Choosing the free vacuum width $s_k=1/(2\omega_k)$ for these modes before Gauss projection removes this initial excess at quadratic order and preserves the limiting count at fixed $n$.

\lead{Thermal trace}
We can remove the thermal divergence of Sec.~\ref{sec:prwind-subgroup} without changing the pulse prediction. Restrict each rotor to a single orbit of the subgroup. Fix $u_X$ at its spherical mean $2/5$, taking $X=(\sqrt{3/5}\,z,\sqrt{2/5}\,w)$ with $z,w$ independent and uniform on $S^5,S^3$ in the Hilbert space and Eq.~\eqref{eq:pr-reset}. Keep the interpolation and the $S^9$ reference average in the phase. The subgroup acts transitively on this product of spheres, and the offsets of the three rotor lattices put their nodes at distinct sites. Fixing each rotor to a representative leaves only links and fermions with residual Gauss constraints, preserving the electric energy. Its heat trace is finite and all other terms are bounded.

The connected analytic orbit spans $\mathbb R^{10}$, hence meets any proper linear subspace in measure zero. The flat-link phase identity of Sec.~\ref{sec:practical-flat} extends by continuity on regular lists and dominated convergence in the references. The restricted vacuum is a subgroup singlet with unchanged $\mathrm L$ covariance. The modified terms commute with the $\mathrm L$ modes, leaving Eq.~\eqref{eq:pt-residual} and the probability interval unchanged for this detector on this trajectory. Other observables sensitive to rotor dynamics would require a separate check with the restricted measure.

\SupplementSection{The pairing field and the continuum limit}{sec:continuum}

The rotor carries gauge charge between two pairs in the vacuum. To see why this need leave no new particle in the continuum, we compare its equal-time fluctuations with its correlations at fixed physical time separation. We then follow the mirror threshold as $a$ decreases and examine the structure of the paired vacuum in $\mathrm{SU}(5)$.

\subsection{Fluctuations of the pairing field}\label{sec:continuum-rotor}

We return to $\mathrm{SU}(5)$ with the full $S^9$ of rotor orientations. For neighboring nodes $c,d$ in one generation, the singlet $B_{cd}=X_c^\dagger U_{c\leftarrow d} X_d$ measures their relative orientation. Here $U_{c\leftarrow d}$ transports a fundamental along a fixed path. To compute the correlation time we set all links to unity.

For each configuration of the pairing field $\mathcal X=\{X_c\}$ let $|\Omega(\mathcal X)\rangle$ be the normalized fermion vacuum. Changing the orientation at one node without rearranging the pairs could excite the fermions. In both solvable limits below the accompanying fermion rotation carries each vacuum into the next with the prescribed phase, and the sea energy is independent of $\mathcal X$. Thus only the amplitude $f$ evolves in a state $f(\mathcal X)|\Omega(\mathcal X)\rangle$.

In the ideal Hamiltonian of the Letter we undo the vacuum rotation $V$ before the approximations of Sec.~\ref{sec:matter-e}. In the practical Hamiltonian we use Eq.~\eqref{eq:pr-reset} on the paired vacuum (Sec.~\ref{sec:practical-flat}). In both cases $f=1$ gives the ground state and the excitation energy acting on $f$ is
\begin{equation}
 \frac{\rho}{a}\sum_c(1-P_c),\qquad
 (P_cf)(\mathcal X)=\int dX_c\,f(\mathcal X),\qquad
 \rho=\begin{cases}
 \delta & \text{ideal Hamiltonian},\\
 2 & \text{practical Hamiltonian}.
 \end{cases}
 \label{eq:continuum-rotor}
\end{equation}
Here $dX_c$ is normalized uniform measure and $\delta$ the slowdown factor. Before singlet projection each nonconstant harmonic on $S^9$ costs $\rho/a$. In the practical model $K_c(f\Omega)=(P_cf)\Omega$, with no assumption on other states.

A component $X_c^i$ excites one rotor, while $B_{cd}=X_c^\dagger X_d$ excites two since it averages to zero over either endpoint. Using $\int dX\,X^iX^{j*}=\delta_{ij}/5$, we obtain at physical Euclidean time $\tau\ge0$
\begin{equation}
 \big\langle X_c^i(\tau)X_c^{j*}(0)\big\rangle
 =\frac{\delta_{ij}}{5}e^{-\rho\tau/a},\qquad
 \big\langle B_{cd}^\dagger(\tau)B_{cd}(0)\big\rangle
 =\frac15 e^{-2\rho\tau/a}.
 \label{eq:continuum-correlator}
\end{equation}
The first correlator is evaluated before projection onto singlets. In the second, both the vacuum and the state created by $B_{cd}$ are singlets (Sec.~\ref{sec:matter-d}), so averaging the ideal Hamiltonian over global $\mathrm{SU}(5)$ preserves their energies. At fixed $\rho$ the correlation times $a/\rho$ and $a/(2\rho)$ shrink to zero with $a$, while the equal-time fluctuations remain unchanged.

For comparison, Sec.~\ref{sec:prrotor-correlations} contracts Fourier modes of different generations in a common Coulomb frame. At identity links each term costs $4/a$ in the practical Hamiltonian. At $g_0=0.01$ the fitted rotor Hamiltonian gives finite-time logarithmic slopes near this scale at both relative momenta [Eq.~\eqref{eq:pro-scalar}]. Screening an adjoint harmonic with the gauge field lets us probe a single rotor [Eq.~\eqref{eq:pro-adjoint}].

\subsection{The mirror threshold in physical units}\label{sec:continuum-threshold}

A light state could couple weakly to these probes. With dynamical links the proof of principle tests an entire band. In physical units the mirror threshold $E_{\rm th}$ is the supremum of excitation energies through which a single change of basis allowed by Sec.~\ref{sec:patch-a} takes the band into $\mathcal Y$. For $\mathrm{SU}(5)$ with the matter parameters of Sec.~\ref{sec:patch-a}, hopping range at most $M$, even $n>2M$, $n\ge10^{61}$ and $0<g_0\le10^{-424}$ we have
\begin{equation}
 0.995\,\frac{\gamma}{a}\ \le\ E_{\rm th}\ \le\ 1.002\,\frac{\gamma}{a},
 \qquad \gamma=\frac{2\delta b_0\sqrt v}{1+v}.
 \label{eq:continuum-threshold}
\end{equation}
With mixing $b_0$ and unscaled speeds $1,v$ for $\mathrm R,\mathrm L'$, Eq.~\eqref{eq:band-threshold} gives $\gamma\simeq9.93\times10^{-45}$ independent of $a$. Equation~\eqref{eq:band-exclusion} gives the lower bound. A singlet containing a mirror and a light hole gives the upper bound [Eqs.~\eqref{eq:band-probe} and~\eqref{eq:band-peak}]. The eleven lattices of Sec.~\ref{sec:compact-b} fall in the first row of Eq.~\eqref{eq:band-peak}, where the hole raises the upper bound.

Within this range of bare couplings, fix the box size $L$ and excitation energy $E$. Decreasing $a=L/n$ eventually gives $aE\le0.995\gamma$. The transformed states through $E$ then vanish outside the admissible region. At almost every configuration where they are nonzero, the rotors, mirrors and other modes outside the long-wavelength $\mathrm L$ sector share a common vacuum. This vacuum can depend on the links. Operators containing mirror fields can still connect light states.

The propagators give a complementary test. In the finite-range matter Hamiltonian set the links to unity, omit the Gauss projection and take infinite volume first. At fixed physical Euclidean frequency $\omega>0$ and zero momentum, Sec.~\ref{sec:gs-pole} gives, in physical units as $a\to0$,
\[
 aG_{\mathrm{LL}}(ia\omega,0)=\frac{iI}{\omega},\qquad
 aG_{\mathrm{RR}}(ia\omega,0)=ia^2\omega\,[A_R+o(1)] .
\]
Here $I$ acts on spin and generation at fixed gauge weight and $A_R$ is the finite inverse second moment of the mirror spectral measure. At zero momentum particle--hole exchange $\Theta$ gives equal mirror weights at opposite energies. Their contributions to the mirror propagator cancel at zero frequency, leaving a zero where the $\mathrm L$ propagator has a pole.

\subsection{The rotor and the Dirac sea}\label{sec:continuum-sea}

In an $\mathrm{SU}(2)_L$ cycle of unit topological charge, spectral flow can lift three quarks and a lepton per generation out of the Dirac sea~\cite{thooft}. Exact fermion number conservation on a finite lattice would require four compensating holes~\cite{Banks91,GSn}. Pairing allows the occupation to fluctuate, but no two of these fermions form a gauge singlet.

To see how two pairs can return a rotor to its $s$-wave, consider one site and one generation. Retain just the unit-strength on-site pairing of $\mathrm R'$ in Sec.~\ref{sec:matter-c}. Write its annihilation part as $p(X)$ and denote the terms coupling $T'T'$ to $X$ and $T'F'$ to $X^*$ by $p_{TT}$ and $p_{TF}$, respectively.

At fixed $X$ the eight flavor pairs of Sec.~\ref{sec:matter-c} each give two independent pairs of spin modes. Each pair is in an equal superposition of empty and filled states. Choosing positive overlap with the empty state $|0\rangle$ gives the normalized fermion vacuum $|\Omega(X)\rangle=2^{-8}\exp[-p(X)^\dagger]|0\rangle$.

The on-site pairing alone leaves the rotor amplitude arbitrary. Choose the singlet with $f=1$ in the basis of Sec.~\ref{sec:continuum-rotor}. In the original variables its projection onto the rotor $s$-wave is $\int dX\,|\Omega(X)\rangle$. The two-fermion term vanishes. The four-fermion term contains $2^{-8}\mathcal Q^\dagger|0\rangle$, where the equal-time contraction in Eq.~\eqref{eq:continuum-correlator} gives
\[
 \mathcal Q=\int dX\,p_{TT}(X)p_{TF}(X)
 =\frac1{40}\epsilon_{ijklm}({T'}^{ij}{T'}^{kl})({T'}^{nm}F'_n).
\]
Up to normalization this is the singlet of Sec.~\ref{sec:sm-c} with auxiliary fields~\cite{EP,Kik16}. For example, the coefficient of
$F'_{4\uparrow}{T'}^{15}_{\uparrow}{T'}^{24}_{\downarrow}{T'}^{34}_{\downarrow}$
in $\mathcal Q$, in this order, is $-2/5$. The terms with $m=2,3$ each contribute $-1/5$. These are precisely the weights and spin projections of the four light levels that cross upward in our unit-charge cycle [Eq.~\eqref{eq:anom-ladder} and Sec.~\ref{sec:sm-c}].

In this component the rotor carries color between a quark pair in the $\overline{\mathbf3}$ and a quark--lepton pair in the $\mathbf3$. The empty state and the four-fermion singlet thus occur with the very same rotor wave function. Their relative amplitude is independent of $a$. Adding the rotor term of Eq.~\eqref{eq:continuum-rotor} in the basis that follows the paired vacuum preserves this amplitude and gives a correlation time $a/\rho$ before singlet projection.

This $QQQ\ell$ term has the quantum numbers of the weak 't~Hooft vertex for one generation~\cite{thooft}. The local pairing algebra alone cannot tell us whether the sea can supply these four light fermions without leaving holes elsewhere. For unit topological charge the index predicts net changes $(\Delta N_{10},\Delta N_{\bar5})=(3,1)$ per generation [Eq.~\eqref{eq:anom-index}]. Section~\ref{sec:anom-control} tests these light charges with dynamical links and leaves the other fields unmeasured. For the proof of principle we can also follow the entire matter state through a slow cycle with prescribed links. After closing, Eq.~\eqref{eq:anom-closed-state} gives the original ground state with just the four particles per generation added, up to a small norm error.

\subsection{The response of the vacuum}\label{sec:continuum-response}

The paired vacuum contributes to the electric energy through its link dependence. In the practical estimate of Sec.~\ref{sec:prrotor-model}, vary $U_\ell\to e^{ib t^\alpha}U_\ell$ as in Sec.~\ref{sec:compact-a}, with the generators of Sec.~\ref{sec:practical-fields}. At fixed $X$ the electric field $-i\partial_b$ acts on a scalar amplitude $\psi$ and a smooth normalized vacuum $|\Omega\rangle$. The component of $-i\partial_b(\psi|\Omega\rangle)$ perpendicular to $|\Omega\rangle$ contributes
\[
 \frac{g_0^2}{2a}|\psi|^2
 \left(\|\partial_b\Omega\|^2-|\langle\Omega|\partial_b\Omega\rangle|^2\right)
\]
to the integrand of the electric energy at $b=0$. The second term of Eq.~\eqref{eq:pro-cost} estimates this vacuum metric locally, without differentiating the sharp projector of Sec.~\ref{sec:patch-a}.

To isolate screening by light matter, return to the finite-range matter Hamiltonian of the proof of principle at fixed coefficients in lattice units. Take zero temperature before infinite volume (Sec.~\ref{sec:gs-transverse}). Perturb the identity links by a spatially uniform field $A_1^\alpha$ of physical Euclidean frequency $\omega>0$, with link angle $aA_1^\alpha$. Including the contact term, the matter coefficient of $\tfrac12\omega^2|A_1^\alpha|^2$ in the Euclidean action per unit spacetime volume is $F_a(\omega)=\Pi_{11}(a\omega,0)/(a\omega)^2$.

With $z=(a\omega)^2$ and $P(z)=\Pi_{11}(\sqrt z,0)$, the static transverse response vanishes at long wavelengths [Eq.~\eqref{eq:gs-static}], excluding a Higgs stiffness in this test. Continuity gives $P(0)=0$. Equation~\eqref{eq:gs-transverse} gives $-2zP''(z)=T_5/(12\pi^2)+O(z)$, where $T_5=3(3/2+1/2)=6$ sums the indices of the light multiplets. Integrating twice gives $F_a(\omega)=[T_5/(12\pi^2)]\log[1/(a\omega)]+c_E+O(z)$. Subtracting at $\omega_*>0$ eliminates the short-distance constant $c_E$,
\begin{equation}
 \lim_{a\to0}\big[F_a(\omega)-F_a(\omega_*)\big]
 =\frac{1}{2\pi^2}\log\frac{\omega_*}{\omega}.
 \label{eq:continuum-response}
\end{equation}
Halving the frequency increases $F_a$ by $\log 2/(2\pi^2)$ in this limit. Three additional massless mirror generations with the same charges and speed would double this coefficient.

\subsection{Matching the dynamical theory}\label{sec:continuum-matching}

To identify the interacting theory we must include gauge fluctuations. Equation~\eqref{eq:continuum-response} gives the matter contribution $-12/(24\pi^2)$ to the one-loop running of the inverse squared coupling. The eleven-lattice comparison takes the full coefficient $B_5=(55-12)/(24\pi^2)$ as input [Eq.~\eqref{eq:compact-tune}]. The gauge contribution $55/(24\pi^2)$ lies outside this calculation.

No two surviving left-handed multiplets can form an $\mathrm{SU}(5)$ singlet mass. Virtual excitations can still shift the independent coefficients of the electric, magnetic and fermion kinetic terms. Equation~\eqref{eq:continuum-threshold} gives a threshold growing as $1/a$ in the proof regime. In the practical construction the estimates of Secs.~\ref{sec:prrotor} and~\ref{sec:prmirror} support scale separation at $g_0=0.01$ in finite volume.

To test convergence in the interacting theory, one would hold the box size $L$ and a measured coupling at $1/L$ fixed while decreasing $a$. After matching propagation speeds one could compare energies in box units and renormalized correlators at fixed physical separations. In Sec.~\ref{sec:prwave-bounds} we match at tree level and follow the ratio $D_e/D_o$ of changes in the polarization contrasts from zero delay at four spacings in a five-channel approximation.

A dimension-three fermion density, if allowed by the lattice symmetries, can shift particle and antiparticle energies in opposite directions. The shift cancels in a pair of the same species and may require tuning to recover CPT symmetry. In the practical construction we could test for it with the singlets $FFT$ and $TTf$ of Sec.~\ref{sec:spin}, one leg per generation. Here $T,F$ denote particles in the $\mathbf{10},\overline{\mathbf5}$ and $f$ the antiparticle of $F$. Subtract the energy of each singlet's CPT conjugate at the same momentum and divide by two. Generation-independent offsets $\mu_T,\mu_F$ then enter in the two independent combinations $\mu_T+2\mu_F$ and $2\mu_T-\mu_F$, respectively.

The practical construction ties the cyclic permutation of the axes to a permutation of the three generations. The rotation test of Sec.~\ref{sec:spin} would require recovery of the spatial rotation at fixed generation labels. Indeed, on an orbit of three distinct charge assignments the combined rotation gives all three cube roots of $-1$ for either handedness, since three applications give a $2\pi$ rotation.

For the same reason one should match velocities in several directions at fixed generation. For example, squared velocities $v_{Ai}^2=1+\epsilon(3\delta_{Ai}-1)$ for the antifive of generation $A$ along axis $i$ respect the combined symmetry. The free one-particle energies along the body diagonal are unchanged. But for a first-generation antifive at momenta $(3,1,1)\pi/L$ and $(1,3,1)\pi/L$ the squared energies in units of $(\pi/L)^2$ are $11+16\epsilon$ and $11-8\epsilon$, respectively. Comparing these momenta on the hole leg of $T_2T_3f_1$ would expose the anisotropy.

\ifnum\OutputMode=2\relax
\clearpage
\twocolumngrid
\bibliography{references}
\fi
\fi
\end{document}